\documentclass[aps,prd,onecolumn,notitlepage,superscriptaddress,nofootinbib,floatfix,11pt]{revtex4-2}

\usepackage{amsmath,amssymb,amsfonts}
\usepackage{bm}
\usepackage{booktabs}
\usepackage{tikz}
\allowdisplaybreaks
\usepackage[colorlinks=true,linkcolor=blue,citecolor=blue,urlcolor=blue]{hyperref}

\newcommand{\cK}{\mathcal{K}}

\newcommand{\cC}{\mathcal{C}}
\newcommand{\cE}{\mathcal{E}}
\newcommand{\cL}{\mathcal{L}}

\AtBeginDocument{\def\ap{\alpha'}} 
\newcommand{\tr}{\mathrm{tr}}

\newcommand{\cS}{\mathcal{S}}
\newcommand{\cH}{\mathcal{H}}
\newcommand{\cF}{\mathcal{F}}
\newcommand{\cD}{\mathcal{D}}
\newcommand{\cA}{\mathcal{A}}
\newcommand{\cB}{\mathcal{B}}
\newcommand{\cR}{\mathcal{R}}
\newcommand{\cG}{\mathcal{G}}
\newcommand{\cN}{\mathcal{N}}
\newcommand{\cM}{\mathcal{M}}
\newcommand{\cP}{\mathcal{P}}
\newcommand{\cJ}{\mathcal{J}}

\newcommand{\fF}{\mathfrak{F}}
\newcommand{\hw}{\widehat\omega^{(-)}}
\newcommand{\hO}{\widehat\Omega^{(-)}}
\newcommand{\fR}{\mathfrak{R}}

\newcommand{\cW}{\mathcal{W}}
\newcommand{\Dm}{\nabla^{\scriptscriptstyle(-)}}
\newcommand{\Dmu}[1]{\nabla^{{\scriptscriptstyle(-)}\,#1}}

\def\un{\underline}
\def\ov{\overline}

\begin{document}

\title{The generalized Bergshoeff--de Roo identification at cubic order: heterotic case}

\author{E. Lescano}
\email{eric.lescano@ijs.si}
\affiliation{Jo\v{z}ef Stefan Institute, Jamova 39, 1000 Ljubljana, Slovenia}
\affiliation{Instituto Superior T\'ecnico, Av. Rovisco Pais 1, 1049-001 Lisboa, Portugal}

\begin{abstract} 
The generalized Bergshoeff--de Roo identification produces, order by order in $\alpha'$, the heterotic corrections fixed by the Green--Schwarz mechanism from an extended double field theory. We carry it to cubic order and obtain the generalized transformations, their deformed brackets and the eight-derivative $O(D,D)$-invariant action, also given in terms of the extended fluxes $F^{(n)}$ through an exact recursive rule. Closure follows from the exact formulation and was verified through cubic order, and the invariance of the action is inherited from the extended theory. The parametrization of the action was done for the purely gravitational sector and the $b$-field contributions. We also consider a cosmological ansatz, reproducing the heterotic coefficients through $\alpha'^{3}$ without the $\zeta(3)$ terms, and a second case with a non-trivial twist, on $\mathbb R_{t}\times S^{3}\times T^{6}$ with $H$-flux. Imposing the identification directly on this background, one can obtain results to all orders in $\alpha'$ and then eliminate the twist, going back to the cosmological Lagrangian. Our results open a new route towards the quartic order on one-dimensional backgrounds.
\end{abstract}

\maketitle

\newpage
\tableofcontents
\newpage

\section{Introduction}
\label{sec:intro}

The low-energy effective action of string theory is organized in a derivative expansion whose coefficients are, in principle, computable from the worldsheet, and whose structure is constrained by the dualities of the theory. For the massless sector of the bosonic and heterotic strings the relevant duality is $O(D,D)$, and double field theory \cite{Siegel,HHZ,HK} is the formalism in which it is manifest in $D$ dimensions before any reduction. How the $\alpha'$ expansion fits into this formalism is well understood at first order: the four-derivative terms of the bosonic and heterotic (and HSZ \cite{HSZ}) theories are captured by a two-parameter deformation of the double Lorentz symmetry \cite{MN}, which after reduction becomes a Green--Schwarz-type deformation of the duality transformations \cite{EHS1,EHS2}. Beyond first order the structure is more intricate. At second order the deformation and the six-derivative action are known \cite{BFMN,LM,BLM2,HW2,HWZ}. At cubic order, however, the transcendental quartic Riemann term does not admit an $O(D,D)$-invariant completion in the frame formulation with undeformed generalized diffeomorphisms \cite{HronekWulff} (see \cite{Lescano:2021} for a review). On the other hand, a formulation of this term in terms of the generalized metric, with deformed generalized diffeomorphisms, has recently been constructed \cite{HMP}. Moreover, from the complementary side of the circle reduction, the T-duality constraint has recently been shown to fix the eight-derivative NS-NS couplings of the heterotic string up to a single parameter, which multiplies the terms proportional to $\zeta(3)$ \cite{PAG}.

The generalized Bergshoeff--de Roo identification \cite{BLM1,BLM2} is a mechanism that produces the duality-covariant $\alpha'$ corrections of the heterotic string that are fixed by the Green--Schwarz mechanism \cite{GS}, formally to all orders. It starts from the heterotic double field theory of \cite{HK}, in which the gauge fields extend the duality group to $O(D,D+k)$, and identifies the gauge algebra with the Lorentz algebra of one chiral sector and the gauge components of the extended frame with the connection components of the extended fluxes. This is the duality-covariant form of the observation of \cite{BdR} that the torsionful spin connection enters the heterotic action as a gauge field. The identification is an implicit recursion, and its perturbative solution generates the higher orders. In \cite{BLM2} the construction was expanded to second order, where it reproduces the known six-derivative results and, through a bi-parametric version in which both sectors are extended, covers the bosonic and HSZ theories as well. The identification has also been reformulated directly in supergravity variables through second order \cite{BP}, and an all-order form of the resulting transformation, together with its gauge algebra, has been proposed in a different setting \cite{GH}.

In this paper we carry the mono-parametric identification to cubic order (we focus on the bosonic sector, neglecting fermions \cite{LNR}). Conceptually, we follow \cite{BLM2} expanding exact expressions one order further and performing one more step of a recursion. In practice, the number of structures grows very fast, so following this method to quartic order is currently impractical. The results are the cubic term of the generalized Green--Schwarz transformation, which has $287$ terms with up to three derivatives of the parameter, the deformed brackets under which the transformations close, and the eight-derivative action, which has $9688$ terms. Closure follows from the exact formulation, and we have verified it at every order through the third with the brackets given here. The invariance of the action is inherited from the construction, since the action and the transformation descend from the same invariant extended theory and the identification is preserved by its symmetry; we do not verify it explicitly at cubic order. The action is also written in a block form in terms of the extended fluxes $F^{(n)}$ and of a few gauge-invariant contractions, which are generated by an exact recursive rule, stated both in the double space and in supergravity variables, so that the results can be reconstructed from the formulas of the paper. We find that the brackets, at this and at the lower orders, take a universal form: a part generated by the generalized diffeomorphism that accompanies the commutator, and a part bilinear in the terms of the Green--Schwarz transformation of the previous orders, which is new at cubic order. Moreover, we show that the inverse vielbein becomes a Lorentz vector after a field redefinition, which we give explicitly through cubic order, and we obtain the purely gravitational couplings: up to covariant field redefinitions they are the Riemann-squared term and, at cubic order, the quartic combination of \cite{BdR}. Finally, we give the redefinition of the two-form through cubic order, after which it transforms with the Green--Schwarz transformation of the Lorentz group, and a form of the action in terms of covariant fields that is exact in the parameter of the expansion. The transformation, the brackets and the complete action, which are what is needed to verify closure and invariance independently, are given in the appendices.

The second part of the paper tests the result. The cosmological ansatz is the natural first test. The $O(D-1,D-1)$ symmetry of the reduced theory classifies the $\alpha'$ corrections completely \cite{HZ1,HZ2}, and the heterotic coefficients are known through order $\alpha'^{3}$ \cite{CHM1,CHM2}. We recover them with the $\zeta(3)$ terms removed, as expected from a construction that is rational at every order. The cosmological ansatz, however, probes the identification only partially: only one flux component is non-zero, the double Lorentz symmetry restricted to it is not deformed, and the two-form sector, in which the Green--Schwarz mechanism acts, drops out. We therefore turn to $\mathbb R_{t}\times S^{3}\times T^{6}$ with $H$-flux on the sphere. This background is a time-dependent generalized Scherk--Schwarz reduction with an $SU(2)$ twist, on which the deformed symmetry and the two-form sector are active, and it contains the near-horizon geometry of the heterotic fivebrane. On this background we reduce the action and the deformed symmetry through order $\alpha'^{3}$. For one orientation of the flux the terms of the dilaton gradient through $\alpha'^{3}$ are those of the expansion of $Q^{2}=1/(h+\alpha'/2)$, with $h$ the flux of the two-form in the left-invariant frame, which is the level shift $k\to k+2$ of the exact $SU(2)$ WZW central charge. The shift is the Chern--Simons contribution of the connection entering the identification to the Lorentz-invariant three-form. In terms of the flux of the latter, the radius of the sphere and the dilaton gradient are related as at two derivatives. For the other orientation the connection entering the identification vanishes in the left-invariant frame and the whole tower vanishes to all orders. With an $SU(2)$ gauge field turned on, the throat of the symmetric fivebrane is not corrected through order $\alpha'^{3}$ if and only if the gauge coupling is tied to $\alpha'$ as the equality of the gauge and Lorentz Chern--Simons coefficients requires.

\begin{figure}[t]
\centering
\begin{tikzpicture}[>=stealth,
box/.style={draw,rounded corners=3pt,align=center,inner sep=6pt,font=\small,text width=4.8cm},
lab/.style={font=\footnotesize,align=center,fill=white,inner sep=2pt}]
\node[box] (ext) at (-3.7,5.2) {Two-derivative extended theory\\ reduced on $\mathbb R_{t}\times S^{3}\times T^{6}$};
\node[box,dashed] (ec) at (3.7,5.2) {Extended theory on the\\ cosmological ansatz};
\node[box] (thr) at (-3.7,1.8) {Cubic throat Lagrangian};
\node[box] (cos) at (3.7,1.8) {Cubic cosmology\\ $c_{2}$, $c_{3}$, $c_{4,0}$, $c_{4,1}$};
\node[box,text width=6.2cm] (dd) at (0,-1.6) {Cubic action in $D$ dimensions, $\cR^{(3,0)}$};
\draw[->,thick] (ext) -- (thr);
\node[lab,anchor=east] at (-4.0,3.5) {identification\\ (section \ref{sec:throatident})};
\draw[->,thick,dashed] (ext) -- (ec);
\node[lab,anchor=south] at (0,5.35) {twist $\to0$};
\draw[->,thick,dashed] (ec) -- (cos);
\node[lab,anchor=west] at (4.0,3.5) {no Green--Schwarz\\ mechanism\\ (section \ref{sec:nocosmo})};
\draw[->,thick] (thr) -- (cos);
\node[lab,anchor=south] at (0,1.95) {twist $\to0$};
\node[lab,anchor=north] at (0,1.65) {(section \ref{sec:triangle})};
\draw[->] (dd.north west) -- (thr.south);
\node[lab,anchor=east] at (-4.1,-0.1) {reduction\\ (section \ref{sec:s3})};
\draw[->] (dd.north east) -- (cos.south);
\node[lab,anchor=west] at (4.1,-0.1) {reduction\\ (section \ref{sec:cosmo})};
\end{tikzpicture}
\caption{The routes to the reduced theories. On the throat the identification acts as a one-dimensional Green--Schwarz mechanism, and the cubic cosmological Lagrangian follows from the cubic throat Lagrangian in the limit in which the twist is set to zero (thick arrows). On the cosmological ansatz the expansion of the extended theory can be evaluated, but the symmetry is not deformed and the mechanism is not visible (dashed arrows). Both results agree with the reductions of the background-independent cubic action (thin arrows).}
\label{fig:triangle}
\end{figure}
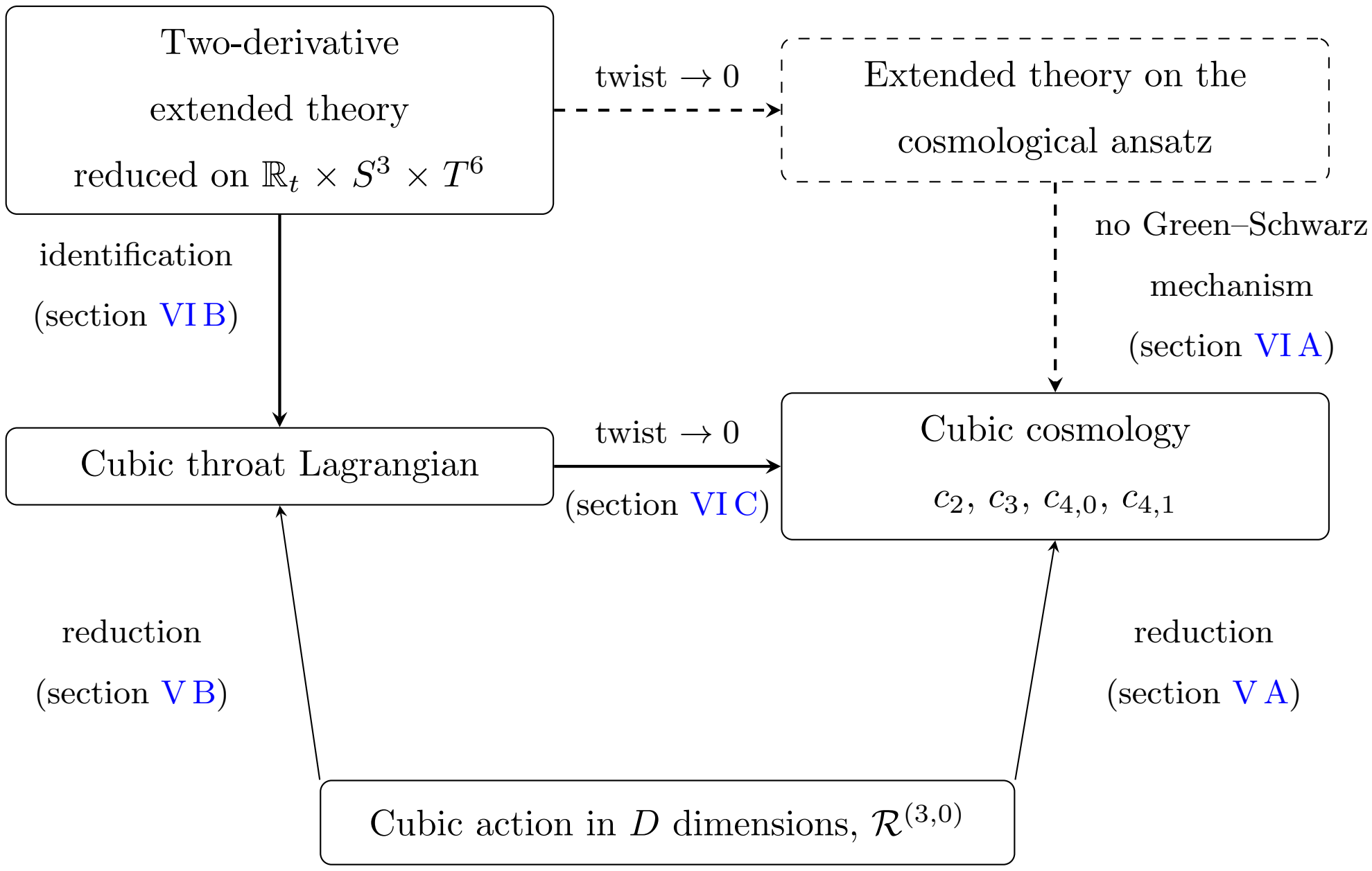

The throat is more than a test background. The background-independent construction cannot be extended to quartic order with the methods of this paper\footnote{This statement refers to standard desktop computers; the computation might be feasible on a computer cluster. The limitation is the amount of RAM required by the canonicalization of the indices, so that at present the corresponding Cadabra \cite{Cadabra1,Cadabra2} code cannot be run, even with the assistance of AI.}. On the other hand, the quantities of interest at that order, the quartic cosmological coefficients and the $\alpha'^{4}$ term of the level shift, are defined on one-dimensional backgrounds. The idea is to impose the identification on a one-dimensional background from the start, as a generalized Scherk--Schwarz identification. Interestingly enough, the cosmological ansatz is not the appropriate setting: the only connection components are the extrinsic curvatures, so the gauge fields are identified with boosts. In this case there are no structure constants and no Chern--Simons structure, and the double Lorentz symmetry restricted to the cosmological class is undeformed through the orders computed. The expansion of the action can still be evaluated, but the mechanism that fixes it is not visible. The throat is the simplest background that provides the missing fluxes and contains the cosmological class as the limit in which the twist is set to zero. The logic is summarized in figure \ref{fig:triangle}: the identification is imposed on the throat, where its mechanism is visible, and the cubic cosmological Lagrangian is then obtained from the cubic throat Lagrangian by setting the twist to zero. On the throat, the deformed symmetry becomes a one-dimensional Green--Schwarz mechanism acting on the vectors of the reduced theory, and the level shift is, at first order, the Chern--Simons shift of the flux by the connection entering the identification. Moreover, the throat potential through order $\alpha'^{3}$ is recovered by evaluating the expansion of the two-derivative extended action directly on the background. None of the reductions that make the background-independent cubic order computationally demanding are needed. On the static round throat one can go further. At the solution the connection entering the identification generates an $so(3)$ algebra, the identification becomes a finite set of algebraic equations, and we solve it in closed form at the solution and to first order around it. This proves that $Q^{2}=1/(h+\alpha'/2)$ holds to all orders in $\alpha'$, with the radius of the supergravity metric given by $1/Q^{2}$, and it gives the first terms of the quartic order on this background. In other words, if we reduce first and identify afterwards, the quartic order on one-dimensional backgrounds becomes a computation of the same kind as the ones presented here.

The identification produces one tower of corrections, the one tied to the Chern--Simons terms, and it is rational at every order. The terms proportional to $\zeta(3)$ are of a different nature. The obstruction of \cite{HronekWulff} excludes them from the frame formulation with undeformed generalized diffeomorphisms, which is the one used here, and a formulation in terms of the generalized metric, with deformed generalized diffeomorphisms, has recently been constructed \cite{HMP}. The two results are complementary: on the cosmological ansatz the coefficients obtained here and those of \cite{HMP} add up to the complete heterotic ones \cite{CHM2}. They also share a practical limitation. Beyond quadratic order the duality-covariant methods have to handle very long expressions, and this is what limits the order that can be reached. In the outlook we argue that the double copy \cite{KLT,BCJ1,BCJ2}, in its action-level form \cite{DHP,LPR}, is a more economical method to construct the $\alpha'$ corrections. The gravitational couplings are products of the kinematic factors of a gauge theory, which are much shorter than the expressions they generate, and the transcendental coefficients enter through the gauge-theory factors. Moreover, the quartic action of \cite{HMP}, built with two $t_{8}$ tensors, one for each chiral sector, has the structure that the double copy of the $t_{8}F^{4}$ operator gives.

The paper is organized as follows. Section \ref{sec:review} reviews the identification in the form in which it is used. Section \ref{sec:cubic} contains the cubic order in the double space: the counting and the new ingredients, the transformation and its closure, the action and its invariance, and the expansion of the extended frame and fluxes from which the action can be reconstructed. Section \ref{sec:sugra} writes the result in terms of supergravity fields: the field redefinition that turns the inverse vielbein into a Lorentz vector, the three-form, the redefinition of the two-form, and the covariant form of the action with its dependence on the three-form and the purely gravitational couplings. Section \ref{sec:tests} contains the two tests: the cosmological ansatz, and the reduction on $\mathbb R_{t}\times S^{3}\times T^{6}$ with the deformed symmetry on the background, the throats and the standard embedding. Section \ref{sec:ssident} imposes the identification directly on the throat: the one-dimensional Green--Schwarz mechanism and why the cosmological ansatz does not display it, the throat potential through cubic order from the extended theory, the exact identification on the round throat, a comparison with the background-independent procedure, and the cosmological Lagrangian at cubic order as the limit of the throat Lagrangian at the same order. Section \ref{sec:conclusions} contains our conclusions and the outlook, where we discuss the quartic order and the terms that the identification cannot produce, those proportional to $\zeta(3)$, for which we propose the action-level double copy.

\subsection{About the appendices}

The appendices collect the cubic transformation, the second-order Lagrangian, the complete cubic action, the second-order terms of the expansion of the extended frame and fluxes, the gauge-invariant contractions at cubic order, the brackets through cubic order, the cubic redefinition of the vielbein, the cubic transformation in supergravity variables, the redefinition of the two-form, the intermediate steps of the cosmological and throat reductions and the first-order potential of the squashed sphere.

The current pre-print is the arXiv version of the paper, and therefore all the appendices are contained in the file. For the submission to a journal, all the appendices will be migrated to a Github repository.

\section{Review of the generalized Bergshoeff--de Roo identification}
\label{sec:review}

In this section we review the mono-parametric identification of \cite{BLM1,BLM2}, in the form in which it is used at cubic order. We follow the notation and the conventions of \cite{BLM2}, which are summarized in table \ref{tab:groups}, and we restrict to the bosonic sector.

\subsection{The extended space and the identification}
\label{sec:ext}
\label{sec:ident}

The starting point is the gauged extension of double field theory \cite{HK} in the frame formulation \cite{Siegel,HHZ}. The duality group and the double Lorentz group are extended to
\begin{equation}
\cG=O(D+p,D+q)\,,\qquad \cH=\un{O(D-1,1)}\times\ov{O(1+p,D+q-1)}\,,\qquad k=p+q\,,
\end{equation}
where $k$ is the dimension of the gauge group $\cK$ produced by the gaugings and $p$ and $q$ count the negative and positive eigenvalues of its Killing metric. The flat metrics of the two factors of the double Lorentz group are $P_{\un a\un b}=-g_{\un a\un b}$ and $\bar P_{\ov a\ov b}=g_{\ov a\ov b}$, with $g$ the Minkowski metric, and we refer to them as the unbarred and barred sectors.

\begin{table}[!htb]
\centering
\renewcommand{\arraystretch}{1.35}
\begin{tabular}{llll}
\toprule
Name & Group & Indices & Metric\\
\midrule
$G$ & $O(D,D)$ & $M$ & $\eta_{MN}$\\
$g$ & $O(p,q)$ & $\tilde\mu$ & $\kappa_{\tilde\mu\tilde\nu}$\\
$\cG$ & $O(D+p,D+q)$ & $\cM=(M,\tilde\mu)$ & $\eta_{\cM\cN}=\mathrm{diag}\big(\eta_{MN},\kappa_{\tilde\mu\tilde\nu}\big)$\\
$\un{\cH}=\un H$ & $\un{O(D-1,1)}$ & $\un{\cA}=\un a$ & $P_{\un a\un b}$\\
$\ov H$ & $\ov{O(1,D-1)}$ & $\ov a$ & $\bar P_{\ov a\ov b}$\\
$\ov h$ & $\ov{O(p,q)}$ & $\ov\alpha$ & $\kappa_{\ov\alpha\ov\beta}$\\
$\ov{\cH}$ & $\ov{O(1+p,D+q-1)}$ & $\ov{\cA}=(\ov a,\ov\alpha)$ & $\bar P_{\ov{\cA}\ov{\cB}}=\mathrm{diag}\big(\bar P_{\ov a\ov b},\kappa_{\ov\alpha\ov\beta}\big)$\\
$\cH$ & $\un{\cH}\times\ov{\cH}$ & $\cA=(\un a,\ov a,\ov\alpha)$ & $\eta_{\cA\cB}=\mathrm{diag}\big(P_{\un a\un b},\bar P_{\ov{\cA}\ov{\cB}}\big)$\\
$H$ & $\un H\times\ov H$ & $A=(\un a,\ov a)$ & $\eta_{AB}=\mathrm{diag}\big(P_{\un a\un b},\bar P_{\ov a\ov b}\big)$\\
\bottomrule
\end{tabular}
\caption{Groups, indices and metrics of the extended space of the heterotic identification, in the notation of \cite{BLM2}.}
\label{tab:groups}
\end{table}

The degrees of freedom are a generalized dilaton $d$ and a generalized frame $\cE_{\cM}{}^{\cA}$ that preserves the $\cG$-invariant metric, $\eta_{\cM\cN}=\cE_{\cM}{}^{\cA}\eta_{\cA\cB}\cE_{\cN}{}^{\cB}$. The local symmetries are the generalized diffeomorphisms and gauge transformations, with parameter $\xi^{\cM}$, and the extended Lorentz transformations, with parameter $\Gamma_{\cA\cB}$,
\begin{align}
\delta d&=\xi^{\cN}\partial_{\cN}d-\tfrac12\,\partial_{\cN}\xi^{\cN}\,,\nonumber\\
\delta\cE_{\cM}{}^{\cA}&=\xi^{\cN}\partial_{\cN}\cE_{\cM}{}^{\cA}+\big(\partial_{\cM}\xi^{\cN}-\partial^{\cN}\xi_{\cM}\big)\cE_{\cN}{}^{\cA}+\hat f_{\cM\cN}{}^{\cP}\,\xi^{\cN}\cE_{\cP}{}^{\cA}+\cE_{\cM}{}^{\cB}\,\Gamma_{\cB}{}^{\cA}\,.
\label{TransformationExtended}
\end{align}
The gaugings $\hat f_{\cM\cN\cP}$ are totally antisymmetric, satisfy the Jacobi identity and obey $\hat f_{\cM\cN}{}^{\cP}\partial_{\cP}=0$, and the strong constraint holds, $\partial_{\cM}\partial^{\cM}X=0$ and $\partial_{\cM}X\,\partial^{\cM}Y=0$ for any fields or parameters $X$ and $Y$. The only non-vanishing components of the gaugings are the internal ones, $\hat f_{\tilde\mu\tilde\nu}{}^{\tilde\rho}=g\,f_{\tilde\mu\tilde\nu}{}^{\tilde\rho}$, with $g$ the gauge coupling, not to be confused with the Minkowski metric, which always carries indices, and $f_{\tilde\mu\tilde\nu}{}^{\tilde\rho}$ the structure constants of $\cK$, and nothing depends on the internal coordinates, $\partial_{\tilde\mu}=0$. The dynamics is encoded in the generalized fluxes
\begin{align}
\cF_{\cA}&=2\,\cD_{\cA}d-\Omega_{\cB\cA}{}^{\cB}\,,\qquad
\cF_{\cA\cB\cC}=3\,\Omega_{[\cA\cB\cC]}+\hat f_{\cM\cN\cP}\,\cE^{\cM}{}_{\cA}\,\cE^{\cN}{}_{\cB}\,\cE^{\cP}{}_{\cC}\,,\nonumber\\
\Omega_{\cA\cB\cC}&=\cD_{\cA}\cE^{\cN}{}_{\cB}\,\cE^{\cP}{}_{\cC}\,\eta_{\cN\cP}\,,\qquad \cD_{\cA}=\cE^{\cM}{}_{\cA}\,\partial_{\cM}\,,
\label{ExtendedFluxes}
\end{align}
which satisfy the identities
\begin{align}
&[\cD_{\cA},\cD_{\cB}]X=\cF_{\cA\cB}{}^{\cC}\,\cD_{\cC}X\,,\qquad
\cD_{[\cA}\cF_{\cB\cC\cD]}=\tfrac34\,\cF_{[\cA\cB}{}^{\cE}\cF_{\cC\cD]\cE}\,,\nonumber\\
&\cD^{\cC}X\,\cD_{\cC}Y=0\,,\qquad
\cD^{\cC}\cD_{\cC}X=\cF^{\cC}\,\cD_{\cC}X\,,
\label{ids}
\end{align}
for any $X$ and $Y$, and
\begin{equation}
2\,\cD_{[\cA}\cF_{\cB]}=-\big(\cD^{\cC}-\cF^{\cC}\big)\cF_{\cA\cB\cC}\,,\qquad
2\,\cD^{\cC}\cF_{\cC}-\cF^{\cC}\cF_{\cC}+\tfrac16\,\cF^{\cC\cD\cE}\cF_{\cC\cD\cE}=\text{const.}\,,
\label{dilids}
\end{equation}
where the constant is proportional to $\hat f_{\cM\cN\cP}\hat f^{\cM\cN\cP}$. The same identities hold in the double space, with vanishing constant, for the fluxes $F_{ABC}$, $F_{A}$ and the flat derivative $D_{A}$ defined in \eqref{fluxes} below, and it is in this form that they are used in section \ref{sec:cubic}. The two-derivative action of the extended space is
\begin{equation}
S=\int dX\,e^{-2d}\,\cR\,,\qquad \cR=\cR_{0}+\cR_{1}+\cR_{2}\,,
\label{ExtendAction}
\end{equation}
where $\cR_{0}$ is a constant and
\begin{align}
\cR_{1}&=2\,\big(\cD^{\ov{\cA}}\cF_{\ov{\cA}}-\cD^{\un{\cA}}\cF_{\un{\cA}}\big)-\big(\cF^{\ov{\cA}}\cF_{\ov{\cA}}-\cF^{\un{\cA}}\cF_{\un{\cA}}\big)\,,\nonumber\\
\cR_{2}&=\frac12\,\big(\cF_{\un{\cA}\ov{\cB}\ov{\cC}}\,\cF^{\un{\cA}\ov{\cB}\ov{\cC}}-\cF_{\ov{\cA}\un{\cB}\un{\cC}}\,\cF^{\ov{\cA}\un{\cB}\un{\cC}}\big)+\frac16\,\big(\cF_{\ov{\cA}\ov{\cB}\ov{\cC}}\,\cF^{\ov{\cA}\ov{\cB}\ov{\cC}}-\cF_{\un{\cA}\un{\cB}\un{\cC}}\,\cF^{\un{\cA}\un{\cB}\un{\cC}}\big)\,.
\label{fluxaction}
\end{align}
Up to a total derivative, $\cR_{1}=\cF^{\ov{\cA}}\cF_{\ov{\cA}}-\cF^{\un{\cA}}\cF_{\un{\cA}}$.

\paragraph*{Parametrization.} The extended frame is parametrized in terms of the double generalized frame $E_{M}{}^{A}$, $k$ vectors $\cA_{M}{}^{\tilde\mu}$ and scalars $e_{\tilde\mu}{}^{\ov\alpha}$,
\begin{align}
\cE_{M}{}^{A}&=(\chi^{\frac12})_{M}{}^{N}\,E_{N}{}^{A}\,, & \cE_{M}{}^{\ov\alpha}&=-\cA_{M}{}^{\tilde\mu}\,e_{\tilde\mu}{}^{\ov\alpha}\,,\nonumber\\
\cE_{\tilde\mu}{}^{A}&=\cA^{M}{}_{\tilde\mu}\,E_{M}{}^{A}\,, & \cE_{\tilde\mu}{}^{\ov\alpha}&=(\Box^{\frac12})_{\tilde\mu}{}^{\tilde\nu}\,e_{\tilde\nu}{}^{\ov\alpha}\,,
\label{FrameParameterizationMono}
\end{align}
where
\begin{equation}
\chi_{MN}=\eta_{MN}-\cA_{M}{}^{\tilde\mu}\,\cA_{N\tilde\mu}\,,\qquad \Box_{\tilde\mu\tilde\nu}=\kappa_{\tilde\mu\tilde\nu}-\cA_{M\tilde\mu}\,\cA^{M}{}_{\tilde\nu}\,,
\label{chibox}
\end{equation}
and the indices are raised and lowered with $\eta_{AB}$, $\eta_{MN}=E_{M}{}^{A}\eta_{AB}E_{N}{}^{B}$, $\kappa_{\ov\alpha\ov\beta}$ and $\kappa_{\tilde\mu\tilde\nu}=e_{\tilde\mu}{}^{\ov\alpha}\kappa_{\ov\alpha\ov\beta}e_{\tilde\nu}{}^{\ov\beta}$. Of the $D(D+k)$ degrees of freedom of the coset $\cG/\cH$, $D^{2}$ are contained in the double frame and the remaining $Dk$ in the components $\cE^{\tilde\mu}{}_{\un a}$. The other components are removed with the gauge fixing
\begin{equation}
\cE^{\tilde\nu}{}_{\ov a}=E^{M}{}_{\ov a}\,\cA_{M}{}^{\tilde\nu}=0\,,\qquad e_{\tilde\mu}{}^{\ov\alpha}=\text{constant}\,,
\label{gaugefixing}
\end{equation}
which breaks $\cH$ to $H$ and fixes the following components of the parameters,
\begin{align}
\Gamma_{\ov\alpha\ov a}&=e^{\tilde\mu}{}_{\ov\alpha}\,(\Box^{-\frac12})_{\tilde\mu}{}^{\tilde\nu}\,\partial_{M}\xi_{\tilde\nu}\,E^{M}{}_{\ov a}\,,\nonumber\\
\Gamma_{\ov\alpha\ov\beta}&=e^{\tilde\mu}{}_{[\ov\alpha}\,e^{\tilde\nu}{}_{\ov\beta]}\,(\Box^{-\frac12})_{\tilde\mu}{}^{\tilde\rho}\Big(\delta(\Box^{\frac12})_{\tilde\rho\tilde\nu}-\cA^{M}{}_{\tilde\nu}\,\partial_{M}\xi_{\tilde\rho}-g\,f_{\tilde\rho\tilde\sigma}{}^{\tilde\tau}\,\xi^{\tilde\sigma}(\Box^{\frac12})_{\tilde\tau\tilde\nu}\Big)\,.
\label{GaugedFixedParametersMono}
\end{align}
After the gauge fixing the matrix $\chi$ is non-trivial only in the unbarred sector,
\begin{equation}
\chi_{\un a\un b}=P_{\un a\un b}-\cE_{\tilde\mu\un a}\,\cE^{\tilde\mu}{}_{\un b}\,,\qquad \cE_{\tilde\mu\un a}=E^{M}{}_{\un a}\,\cA_{M\tilde\mu}\,.
\label{chi}
\end{equation}

\paragraph*{The identification.} The theory has two gauge groups, and both have generalized connections. The connection of $\cK$ is the projected field $\cE_{\tilde\mu\un a}$, whose transformation follows from \eqref{TransformationExtended},
\begin{equation}
\delta\cE_{\tilde\mu\un a}=\widehat{\cal L}_{\xi}\cE_{\tilde\mu\un a}-\cD_{\un a}\xi_{\tilde\mu}+g\,f_{\tilde\mu\tilde\nu}{}^{\tilde\rho}\,\xi^{\tilde\nu}\cE_{\tilde\rho\un a}+\cE_{\tilde\mu\un d}\,\Gamma^{\un d}{}_{\un a}\,,
\label{TransformationA}
\end{equation}
with $\widehat{\cal L}_{\xi}$ the generalized Lie derivative of the double space. The connection of the Lorentz group $\ov{\cH}$ is the projection $\cF_{\un a\ov{\cB}\ov{\cC}}$ of the extended fluxes, which transforms as
\begin{equation}
\delta\cF_{\un a\ov{\cB}\ov{\cC}}=\widehat{\cal L}_{\xi}\cF_{\un a\ov{\cB}\ov{\cC}}-\cD_{\un a}\Gamma_{\ov{\cB}\ov{\cC}}+2\,\cF_{\un a\ov{\cD}[\ov{\cC}}\,\Gamma^{\ov{\cD}}{}_{\ov{\cB}]}+\cF_{\un d\ov{\cB}\ov{\cC}}\,\Gamma^{\un d}{}_{\un a}\,.
\label{TransformationFProjected}
\end{equation}
The former are independent degrees of freedom and the latter are composite, but they transform in the same way with respect to different groups. If the two groups are chosen to coincide, $\cK=\ov{\cH}$, the adjoint index $\tilde\mu$ is converted into a pair of indices of $\ov{\cH}$ with the generators $(t^{\tilde\mu})_{\ov{\cA}\ov{\cB}}$, which satisfy
\begin{equation}
(t^{\tilde\mu})_{\ov{\cA}\ov{\cB}}\,(t_{\tilde\nu})^{\ov{\cA}\ov{\cB}}=X_{R}\,\delta^{\tilde\mu}_{\tilde\nu}\,,\qquad
(t^{\tilde\mu})_{\ov{\cA}\ov{\cB}}\,(t_{\tilde\mu})^{\ov{\cC}\ov{\cD}}=X_{R}\,\delta^{\ov{\cC}\ov{\cD}}_{\ov{\cA}\ov{\cB}}\,,\qquad
f_{\tilde\mu\tilde\nu}{}^{\tilde\rho}=-\frac{2}{X_{R}}\,(t_{\tilde\mu})_{\ov{\cA}}{}^{\ov{\cB}}\,(t_{\tilde\nu})_{\ov{\cB}}{}^{\ov{\cC}}\,(t^{\tilde\rho})_{\ov{\cC}}{}^{\ov{\cA}}\,,
\label{generators}
\end{equation}
with $X_{R}$ the Dynkin index of the representation. With
\begin{equation}
\cE_{\un a\ov{\cB}\ov{\cC}}=-g\,\cE_{\tilde\mu\un a}\,(t^{\tilde\mu})_{\ov{\cB}\ov{\cC}}\,,\qquad
\xi_{\ov{\cB}\ov{\cC}}=-g\,\xi_{\tilde\mu}\,(t^{\tilde\mu})_{\ov{\cB}\ov{\cC}}\,,
\label{IndexRelation}
\end{equation}
the transformation \eqref{TransformationA} takes the form \eqref{TransformationFProjected} with $\Gamma_{\ov{\cB}\ov{\cC}}$ replaced by $\xi_{\ov{\cB}\ov{\cC}}$, which shows how to identify the gauge vectors with the generalized fluxes,
\begin{equation}
\boxed{\;
\begin{aligned}
\xi_{\ov{\cA}\ov{\cB}}&=-g\,\xi_{\tilde\mu}\,(t^{\tilde\mu})_{\ov{\cA}\ov{\cB}}=\Gamma_{\ov{\cA}\ov{\cB}}\,,\\
\cE_{\un a\ov{\cB}\ov{\cC}}&=-g\,\cE_{\tilde\mu\un a}\,(t^{\tilde\mu})_{\ov{\cB}\ov{\cC}}=\cF_{\un a\ov{\cB}\ov{\cC}}\,.
\end{aligned}\;}
\label{ident}
\end{equation}
This is the generalized Bergshoeff--de Roo identification. It is exact, and for this reason it generates an infinite tower of higher derivatives, as opposed to the original identification \cite{BdR}, which holds to first order. Since $\dim\cK=k$ and $\dim\ov{\cH}=(D+k)(D+k-1)/2$ differ for any finite $k$, it requires the groups to be infinite dimensional \cite{BLM1}. The right-hand side of \eqref{ident} depends on the vectors themselves, so the identification is an implicit equation,
\begin{equation}
\cE_{\tilde\mu\un a}=-\frac{1}{g\,X_{R}}\,\cF_{\un a\ov{\cB}\ov{\cC}}\,(t_{\tilde\mu})^{\ov{\cB}\ov{\cC}}\,,
\label{identimplicit}
\end{equation}
which is solved perturbatively in $1/g$. At leading order the vectors are the connection components $F_{\un a\ov b\ov c}$ of the double space, their kinetic term becomes the Riemann-squared term built from them and their Chern--Simons terms in the three-form become the Lorentz ones \cite{BLM1}, which is the structure of the four-derivative heterotic action of \cite{BdR}. The higher orders of the solution generate the higher-derivative corrections.

\subsection{The perturbative expansion}
\label{sec:recursion}
\label{sec:exactform}

After the identification the remaining degrees of freedom are the generalized frame $E_{M}{}^{A}$ and the dilaton $d$. The gauge transformations of the vectors become higher-derivative corrections to the double Lorentz transformations, and the exact transformation of the generalized frame is \cite{BLM2}
\begin{align}
\delta E_{M}{}^{\ov a}&=\widehat{\cal L}_{\xi}E_{M}{}^{\ov a}+E_{M}{}^{\ov b}\,\Lambda_{\ov b}{}^{\ov a}-\frac{1}{g^{2}X_{R}}\,E_{M}{}^{\un c}\,(\chi^{-\frac12})_{\un c}{}^{\un b}\,\cF_{\un b\ov{\cC}\ov{\cD}}\,D^{\ov a}\Gamma^{\ov{\cC}\ov{\cD}}\,,\nonumber\\
\delta E_{M}{}^{\un a}&=\widehat{\cal L}_{\xi}E_{M}{}^{\un a}+E_{M}{}^{\un b}\,\Lambda_{\un b}{}^{\un a}+\frac{1}{g^{2}X_{R}}\,\partial_{\ov M}\Gamma^{\ov{\cC}\ov{\cD}}\,(\chi^{-\frac12})^{\un a}{}_{\un b}\,\cF^{\un b}{}_{\ov{\cC}\ov{\cD}}\,,
\label{exact}
\end{align}
where $\partial_{\ov M}=E_{M}{}^{\ov a}D_{\ov a}$, the fluxes and the flat derivatives of the double space are
\begin{equation}
F_{ABC}=3\,D_{[A}E^{M}{}_{B}\,E^{N}{}_{C]}\,\eta_{MN}\,,\qquad F_{A}=2\,D_{A}d-\partial_{M}E^{M}{}_{A}\,,\qquad D_{A}=E^{M}{}_{A}\,\partial_{M}\,,
\label{fluxes}
\end{equation}
and the Lorentz parameters of the double space are redefined as
\begin{equation}
\Lambda_{\un a\un b}=\big(\chi^{\frac12}\,\Gamma\,\chi^{-\frac12}\big)_{\un a\un b}+\big(\chi^{\frac12}\,\delta\chi^{-\frac12}\big)_{\un a\un b}-R_{\un a\un b}\,,\qquad \Lambda_{\ov a\ov b}=\Gamma_{\ov a\ov b}\,,
\label{Lamredef}
\end{equation}
with the compensating transformation \cite{BLM2}
\begin{equation}
R_{\un a\un b}=-\frac{1}{g^{2}X_{R}}\,D_{\un a}\Gamma^{\ov{\cC}\ov{\cD}}\,(\chi^{-\frac12})_{\un b}{}^{\un c}\,\cF_{\un c\ov{\cC}\ov{\cD}}\,.
\label{Rcomp}
\end{equation}
The expansion is obtained by splitting the indices $\ov{\cA}=(\ov a,\ov\alpha)$ in the contractions of \eqref{exact}, replacing the components of the parameters by \eqref{GaugedFixedParametersMono} and \eqref{Lamredef}, and the components of the fluxes by
\begin{align}
\cF_{\un a\ov b\ov c}={}&(\chi^{\frac12})_{\un a}{}^{\un e}\,F_{\un e\ov b\ov c}\,,\label{FabcGF}\\
\cF_{\un a\ov b\ov\gamma}={}&-\Big[(\chi^{\frac12})_{\un a}{}^{\un e}\big(\cE_{\tilde\mu}{}^{\un d}\,F_{\ov b\un d\un e}+D_{\ov b}\cE_{\tilde\mu\un e}\big)-D_{\ov b}(\Box^{\frac12})_{\tilde\mu}{}^{\tilde\nu}\,\cE_{\tilde\nu\un a}\Big]\,e^{\tilde\mu}{}_{\ov\gamma}\,,\label{FabgammaGF}\\
\cF_{\un a\ov\alpha\ov\beta}={}&g\,f_{\tilde\mu\tilde\nu}{}^{\tilde\lambda}\,\cE_{\tilde\lambda\un a}\,(\Box^{\frac12})^{\tilde\mu}{}_{\tilde\rho}\,(\Box^{\frac12})^{\tilde\nu}{}_{\tilde\sigma}\,e^{\tilde\rho}{}_{\ov\alpha}\,e^{\tilde\sigma}{}_{\ov\beta}
+(\chi^{\frac12})_{\un a}{}^{\un b}\,\cE_{\tilde\mu}{}^{\un c}\,e^{\tilde\mu}{}_{[\ov\alpha}\,e^{\tilde\nu}{}_{\ov\beta]}\Big[F_{\un b\un c\un d}\,\cE_{\tilde\nu}{}^{\un d}+2\,D_{\un c}\cE_{\tilde\nu\un b}-D_{\un b}\cE_{\tilde\nu\un c}\Big]\nonumber\\
&+e^{\tilde\mu}{}_{[\ov\alpha}\,e^{\tilde\nu}{}_{\ov\beta]}\,D_{\un b}(\Box^{\frac12})^{\tilde\rho}{}_{\tilde\mu}\Big[(\chi^{\frac12})_{\un a}{}^{\un b}\,(\Box^{\frac12})_{\tilde\nu\tilde\rho}+2\,\cE_{\tilde\rho\un a}\,\cE_{\tilde\nu}{}^{\un b}\Big]\,.
\label{Fint}
\end{align}
These replacements are exact. They depend on $\cE_{\tilde\mu\un a}$, but at a higher order in $g^{-1}$, except for the first term of \eqref{Fint}, which rescales the leading contribution. In the last term of \eqref{Fint} the coefficient of $\cE_{\tilde\rho\un a}\cE_{\tilde\nu}{}^{\un b}$ is two, as in the bi-parametric expression given in the appendix of \cite{BLM2}; this term does not contribute to the orders computed there, and we come back to it in section \ref{sec:counting}.

The expansion parameter arises in the following way. The contractions in \eqref{exact} are of the form
\begin{equation}
\Psi_{\ov{\cA}\ov{\cB}}\,\Phi^{\ov{\cA}\ov{\cB}}=\Psi_{\ov a\ov b}\,\Phi^{\ov a\ov b}+\Psi_{\ov a\ov\beta}\,\Phi^{\ov a\ov\beta}+\Psi_{\ov\alpha\ov b}\,\Phi^{\ov\alpha\ov b}+\Psi_{\ov\alpha\ov\beta}\,\Phi^{\ov\alpha\ov\beta}\,.
\label{IndexDecomp1}
\end{equation}
The mixed terms are of higher order, and the purely internal term satisfies, as a consequence of the identification,
\begin{equation}
\Psi_{\ov\alpha\ov\beta}\,\Phi^{\ov\alpha\ov\beta}=\frac{1}{X_{R}}\,\Psi_{\ov{\cA}\ov{\cB}}\,\Phi^{\ov{\cA}\ov{\cB}}+\text{higher order}\,,
\label{IndexDecomp2}
\end{equation}
so that the internal contraction can be eliminated,
\begin{equation}
\frac{1}{g^{2}X_{R}}\,\Psi_{\ov{\cA}\ov{\cB}}\,\Phi^{\ov{\cA}\ov{\cB}}=\frac b2\,\Psi_{\ov a\ov b}\,\Phi^{\ov a\ov b}+\text{higher order}\,,\qquad
b=\frac{2}{g^{2}\big(X_{R}-1\big)}\,.
\label{bdef}
\end{equation}
The heterotic string corresponds to $b=-\ap$ in the conventions used below, see section \ref{sec:cosmo}. At higher orders these relations hold for sums of terms with more than two contracted indices, and not for the individual terms \cite{BLM2}. Repeating the procedure recursively gives the generalized Green--Schwarz transformation,
\begin{align}
\delta E_{M}{}^{\ov a}&=\widehat{\cal L}_{\xi}E_{M}{}^{\ov a}+E_{M}{}^{\ov b}\,\Lambda_{\ov b}{}^{\ov a}+E_{M}{}^{\un b}\,\Delta_{\un b}{}^{\ov a}\,,\nonumber\\
\delta E_{M}{}^{\un a}&=\widehat{\cal L}_{\xi}E_{M}{}^{\un a}+E_{M}{}^{\un b}\,\Lambda_{\un b}{}^{\un a}-E_{M}{}^{\ov b}\,\Delta^{\un a}{}_{\ov b}\,,\qquad
\Delta=\Delta^{(1)}+\Delta^{(2)}+\dots\,,
\label{gGSgeneral}
\end{align}
where $\Delta^{(n)}$ is of order $b^{n}$ and the two transformations are related by the condition that the frame remains $G$-valued. Up to second order \cite{MN,BLM1,BLM2},
\begin{equation}
\boxed{\;
\begin{aligned}
\Delta^{(1)}{}_{\un b}{}^{\ov a}={}&-\frac b2\,F_{\un b\ov c\ov d}\,D^{\ov a}\Lambda^{\ov c\ov d}\,,\\[1ex]
\Delta^{(2)}{}_{\un b}{}^{\ov a}={}&-\frac{b^{2}}{2}\Big[D^{\ov a}D^{\ov c}\Lambda^{\ov e\ov f}\big(F_{\ov c\un d\un b}\,F^{\un d}{}_{\ov e\ov f}+D_{\ov c}F_{\un b\ov e\ov f}\big)
-F_{\un b\ov e\ov f}\,F_{\un c\ov d}{}^{\ov f}\big(F^{\un c\ov h\ov d}\,D^{\ov a}\Lambda_{\ov h}{}^{\ov e}-F^{\un c\ov h\ov e}\,D^{\ov a}\Lambda_{\ov h}{}^{\ov d}\big)\\
&\qquad+F^{\un c}{}_{\ov e\ov f}\,D^{\ov a}\Lambda^{\ov e}{}_{\ov g}\big(F_{\un b\un c\un d}\,F^{\un d\ov g\ov f}-D_{\un b}F_{\un c}{}^{\ov g\ov f}+2\,D_{\un c}F_{\un b}{}^{\ov g\ov f}\big)
+F_{\un b\ov e\ov f}\,D^{\ov a}\big(D^{\un c}\Lambda^{\ov e\ov d}\,F_{\un c\ov d}{}^{\ov f}\big)\Big]\,.
\end{aligned}\;}
\label{gGS1}
\end{equation}
The same procedure applied to the action \eqref{ExtendAction} gives $S=\int dX\,e^{-2d}\big(\cR^{(0,0)}+b\,\cR^{(1,0)}+b^{2}\,\cR^{(2,0)}+\dots\big)$, where the two labels count the powers of the two parameters of \cite{BLM2}; this is the case in which only one of the two parameters of \cite{BLM2} is turned on, and the label of the other one vanishes. The two-derivative term is the generalized Ricci scalar,
\begin{equation}
\cR^{(0,0)}=2\,D^{\ov a}F_{\ov a}-F^{\ov a}F_{\ov a}+\frac12\,F_{\un a\ov b\ov c}\,F^{\un a\ov b\ov c}+\frac16\,F_{\ov a\ov b\ov c}\,F^{\ov a\ov b\ov c}-\Big(\{\ov a,\ov b,\ov c,\dots\}\leftrightarrow\{\un a,\un b,\un c,\dots\}\Big)\,,
\label{R0def}
\end{equation}
$\cR^{(1,0)}$ is the four-derivative Lagrangian of \cite{MN} and $\cR^{(2,0)}$ the six-derivative Lagrangian of \cite{BLM2}. Since the transformation mixes different orders, the variation of $\cR^{(1,0)}$ under the undeformed Lorentz transformation cancels the variation of $\cR^{(0,0)}$ under $\Delta^{(1)}$, and similarly at higher orders. All the replacements above are exact, so extending the construction to a given order requires no new structural input, only one more step of the recursion; what makes it non-trivial is the growth in the number of structures, together with the cyclic relations with more extended indices and the components of the fluxes and of the parameters with more than one internal index.

\section{The generalized BdR identification at cubic order}
\label{sec:cubic}

In this section we present the construction in the double space. We start by listing, in section \ref{sec:counting}, the ingredients that are needed beyond the quadratic order. Section \ref{sec:closure} gives the transformation of the generalized frame and its closure. Section \ref{sec:action3} gives the action, and section \ref{sec:fluxexp} the expansion of the extended frame and fluxes from which the action is reconstructed, which is used again in sections \ref{sec:sugra} and \ref{sec:ssident}.

\subsection{New ingredients at cubic order}
\label{sec:counting}

We organize the expansion in powers of $g^{-1}$; a contribution of order $g^{-2n}$ is of order $b^{n}$. The transformation \eqref{exact} has an explicit factor $g^{-2}$, so the cubic order $g^{-6}$ of the transformation requires every object multiplying it to relative order $g^{-4}$. These are the matrix functions to second order in $\chi-1$,
\begin{equation}
\chi^{\frac12}=1+\tfrac12(\chi-1)-\tfrac18(\chi-1)^{2}+O(g^{-6})\,,\qquad
\chi^{-\frac12}=1-\tfrac12(\chi-1)+\tfrac38(\chi-1)^{2}+O(g^{-6})\,,
\label{chiexp}
\end{equation}
with $\chi$ the matrix \eqref{chi}, for which $\chi-1$ is of order $g^{-2}$, the inversion of \eqref{Lamredef} to order $g^{-4}$,
\begin{align}
\Gamma={}&\Lambda-\tfrac12[\chi,\Lambda]+\tfrac38(\chi-1)^{2}\Lambda-\tfrac18\Lambda(\chi-1)^{2}-\tfrac14(\chi-1)\Lambda(\chi-1)\nonumber\\&+\tfrac12\,\delta\chi-\tfrac18\,\delta\chi\,(\chi-1)-\tfrac38(\chi-1)\,\delta\chi+\chi^{-\frac12}R\,\chi^{\frac12}+O(g^{-6})\,,
\label{GammaLam}
\end{align}
where all the objects are matrices in the unbarred sector and $\delta\chi$ is the variation of $\chi$ given in \eqref{TDelta} below, the gauge-fixed components \eqref{GaugedFixedParametersMono} of the parameters and the components \eqref{FabgammaGF} and \eqref{Fint} of the fluxes one order beyond the ones used at second order, and the cyclic relations with six extended indices. The right-hand side of \eqref{GammaLam} is antisymmetric: its symmetric part vanishes as a consequence of \eqref{TDelta}, and the antisymmetric part of the three terms with $\delta\chi$ is $\frac18[\delta\chi,\chi]$. In the action, the cubic order is $g^{-6}$ in \eqref{ExtendAction}, expanded to eight derivatives.

Two technical points deserve mention. The first one is that the reduction of the contractions with six extended indices produces additional terms, generated by the reordering of generators inside traces, which are the analogues of the anomalous terms found at second order in \cite{BLM2}. For the powers of $g^{-2}$ and $X_{R}$ to combine into $b^{3}$, these terms have to cancel among themselves, and they do. Explicitly, let $A_{1\,\ov{\cA}\ov{\cB}},\dots,A_{k\,\ov{\cA}\ov{\cB}}$ be elements of the extended barred Lorentz algebra, let $e(A)_{\tilde\mu}=-\frac{1}{g X_{R}}A_{\ov{\cB}\ov{\cC}}(t_{\tilde\mu})^{\ov{\cB}\ov{\cC}}$ be the vector associated with $A_{\ov{\cA}\ov{\cB}}$ as in \eqref{identimplicit}, and $\hat A_{\ov\alpha\ov\beta}=g\,f_{\ov\alpha\ov\beta}{}^{\ov\gamma}\,e^{\tilde\mu}{}_{\ov\gamma}\,e(A)_{\tilde\mu}$ its adjoint action on the gauge algebra. The relations \eqref{generators} are those of the generators of an orthogonal algebra in the representation of antisymmetric tensors, for which
\begin{equation}
\hat A_{1\,\ov\alpha_{1}}{}^{\ov\alpha_{2}}\,\hat A_{2\,\ov\alpha_{2}}{}^{\ov\alpha_{3}}\cdots\hat A_{k\,\ov\alpha_{k}}{}^{\ov\alpha_{1}}=\frac12\sum_{S\subseteq\{1,\dots,k\}}\Big[(A_{S})_{\ov{\cA}}{}^{\ov{\cA}}\,(A_{\bar S})_{\ov{\cB}}{}^{\ov{\cB}}-(A_{S})_{\ov{\cA}}{}^{\ov{\cB}}\,(A_{\bar S})_{\ov{\cB}}{}^{\ov{\cA}}\Big]\,,\qquad \delta_{\ov{\cA}}{}^{\ov{\cA}}=2+\frac{1}{X_{R}}\,,
\label{cyclicgeneral}
\end{equation}
where the indices $\ov{\cA}$, $\ov{\cB}$ run over the extended barred space and $\ov\alpha_{i}$ over the internal directions, $(A_{S})_{\ov{\cA}}{}^{\ov{\cB}}=A_{i_{1}\ov{\cA}}{}^{\ov{\cC}_{1}}A_{i_{2}\ov{\cC}_{1}}{}^{\ov{\cC}_{2}}\cdots A_{i_{n}\ov{\cC}_{n-1}}{}^{\ov{\cB}}$ is the ordered product of the $A_{i}$ with $i\in S=\{i_{1}<\dots<i_{n}\}$, equal to $\delta_{\ov{\cA}}{}^{\ov{\cB}}$ for the empty set, and $\bar S$ is the complement of $S$. The value of $\delta_{\ov{\cA}}{}^{\ov{\cA}}$ to be used in this formula is fixed by the case $k=2$. For $k=2$ and $k=3$ the right-hand side is $\frac{1}{X_{R}}A_{1\,\ov{\cA}_{1}}{}^{\ov{\cA}_{2}}\cdots A_{k\,\ov{\cA}_{k}}{}^{\ov{\cA}_{1}}$, which is the relation \eqref{IndexDecomp2}. For $k\geq4$ it contains products of two such contractions and contractions with the factors in a different order, and these are the additional terms. Through cubic order the relation is needed for $k\leq6$. Let
\begin{equation}
\tr(i_{1}i_{2}\cdots i_{n})\equiv A_{i_{1}\,\ov{\cA}_{1}}{}^{\ov{\cA}_{2}}\,A_{i_{2}\,\ov{\cA}_{2}}{}^{\ov{\cA}_{3}}\cdots A_{i_{n}\,\ov{\cA}_{n}}{}^{\ov{\cA}_{1}}
\label{trdef}
\end{equation}
denote the contraction of $n$ of these matrices in the given order. Since they are antisymmetric, it is invariant under cyclic permutations of the labels, it is multiplied by $(-1)^{n}$ when their order is reversed, and $\tr(i)=0$. In terms of independent contractions, the right-hand side of \eqref{cyclicgeneral} for $k=4$, $5$ and $6$ contains $\tr(12\cdots k)$ with coefficient $\frac{1}{X_{R}}-(k-2)$, contractions with the matrices in a different order and products of two contractions. In each case the term with $\frac{1}{X_{R}}$ is the one that is kept in \eqref{IndexDecomp2}, and all the remaining ones are the additional terms, which have to cancel in the combinations that appear in the transformation and in the action.

The second point concerns the component \eqref{Fint} of the extended fluxes, with one unbarred index and two internal indices, which contains a term with the flat derivative of $\Box^{\frac12}$. This term first contributes at order $b^{3}$. Its second part, $\cE_{\tilde\rho\un a}\cE_{\tilde\nu}{}^{\un b}$, enters with coefficient two. This is the coefficient of the corresponding term of the bi-parametric flux decomposition in the appendix of \cite{BLM2}, while in the mono-parametric expression of that reference it is written with unit coefficient, and it is confirmed by closure: with any other value the cubic-order transformation does not close.

Since the split of a contraction of a given order produces contributions at all higher orders, the solution is a recursive linear problem, which we solve order by order, keeping every intermediate order. The resulting expressions are linear combinations of contractions of fluxes and flat derivatives, which we reduce to a basis of independent structures: modulo the Bianchi identities for the transformation, and modulo the strong constraint for the second-order action, which is then simplified by adding to it combinations of the commutator, Bianchi and strong-constraint identities \eqref{ids}, chosen so as to reduce the number of terms. At cubic order the transformation $\Delta^{(3)}$ is given in such a basis (section \ref{sec:closure}), and it is the only cubic list for which identities are used: the cubic action and the gauge-invariant contractions are given as they result from the expansion, without the use of these identities.

\subsection{The generalized Green--Schwarz transformation to cubic order}
\label{sec:closure}
\label{sec:gs3}

Up to six derivatives, the transformation of the double generalized frame is
\begin{equation}
\boxed{\;
\begin{aligned}
\delta E_{M}{}^{\ov a}&=\widehat{\cal L}_{\xi}E_{M}{}^{\ov a}+E_{M}{}^{\ov b}\,\Lambda_{\ov b}{}^{\ov a}+E_{M}{}^{\un b}\,\big(\Delta^{(1)}+\Delta^{(2)}+\Delta^{(3)}\big)_{\un b}{}^{\ov a}+O(b^{4})\,,\\
\delta E_{M}{}^{\un a}&=\widehat{\cal L}_{\xi}E_{M}{}^{\un a}+E_{M}{}^{\un b}\,\Lambda_{\un b}{}^{\un a}-E_{M}{}^{\ov b}\,\big(\Delta^{(1)}+\Delta^{(2)}+\Delta^{(3)}\big)^{\un a}{}_{\ov b}+O(b^{4})\,,
\end{aligned}\;}
\label{gGS3}
\end{equation}
where the second transformation follows from the first one by the condition that the frame remains $G$-valued, $\Delta^{(1)}$ and $\Delta^{(2)}$ are given in \eqref{gGS1}, and $\Delta^{(3)}$ is the new result. It is given in appendix \ref{app:gs3}. It contains terms with up to three flat derivatives acting on the parameter and up to five fluxes; written in a basis of $332$ structures that are independent modulo Bianchi identities, $287$ of them have non-vanishing coefficients. Every term carries exactly one parameter $\Lambda_{\ov c\ov d}$ with barred indices, differentiated at least once: as at lower orders, the deformation is a transformation of the unbarred frame by the barred parameter, and the barred frame transforms covariantly.

Closure of \eqref{gGS3} holds to all orders as a consequence of the exact formulation: the transformation is an extended Lorentz transformation with parameter $\Gamma(\Lambda)$, accompanied by the extended generalized diffeomorphism along the internal directions with parameter $\xi^{\tilde\mu}(\Lambda)$ that preserves the gauge fixing, and the commutator of two such transformations is again one of them. The bracket of the physical parameters is therefore obtained by composing the extended parameters and mapping back,
\begin{equation}
\Gamma_{12}=-[\Gamma_{1},\Gamma_{2}]-\delta_{1}\Gamma_{2}+\delta_{2}\Gamma_{1}\,,\qquad
\xi_{12}=-[\xi_{1},\xi_{2}]_{\rm C}-\delta_{1}\xi_{2}+\delta_{2}\xi_{1}\,,\qquad
\Lambda_{12}=\Lambda(\Gamma_{12})\,,
\label{exactbracket}
\end{equation}
where the variations account for the field dependence of $\Gamma(\Lambda)$ and $\xi(\Lambda)$, the C-bracket of the extended generalized vectors $\xi_{i}$ produces a double generalized diffeomorphism with parameter $\xi_{12}^{M}\propto\xi_{1}^{\tilde\mu}\partial^{M}\xi_{2\tilde\mu}$, and the map $\Lambda(\Gamma)$ is \eqref{Lamredef}. Expanding \eqref{exactbracket} with the same rules as the transformation gives the deformed brackets order by order; through second order they are the ones of \cite{BLM2}, and the cubic-order brackets $\Lambda_{12}^{(3)}$ and $\xi_{12}^{(3)}$, obtained in this way, are given in appendix \ref{app:brackets}.

Closure is nevertheless the main consistency check of the transformation, because the expansion of the exact formulas is the non-trivial step of the construction. The transformations \eqref{gGS3} must close, together with the generalized diffeomorphisms, into transformations of the same form with field-dependent parameters,
\begin{equation}
[\delta_{\Lambda_{1}},\delta_{\Lambda_{2}}]=-\delta_{\Lambda_{12}}-\delta_{\xi_{12}}\,,\qquad
\Lambda_{12}=-[\Lambda_{1},\Lambda_{2}]+b\,\Lambda_{12}^{(1)}+b^{2}\Lambda_{12}^{(2)}+b^{3}\Lambda_{12}^{(3)}\,,\qquad
\xi_{12}=b\,\xi_{12}^{(1)}+b^{2}\xi_{12}^{(2)}+b^{3}\xi_{12}^{(3)}\,,
\label{closure}
\end{equation}
with the brackets corrected order by order. Here $[\delta_{1},\delta_{2}]=\delta_{1}\delta_{2}-\delta_{2}\delta_{1}$ with $\delta_{2}$ acting first, the sign of the right-hand side is the one of \cite{BLM2}, and $\delta_{\xi}=\widehat{\cal L}_{\xi}$ is the generalized Lie derivative. In appendix \ref{app:brackets} the brackets are written in the form $\Lambda_{12}=S_{12}+D\xi_{12}+\xi_{12}F$, with $S_{12}$ the part of the bracket that is not generated by the generalized diffeomorphism; at cubic order $S^{(3)}_{12}$ and $\xi^{(3)}_{12}$ are new. An all-order form of the transformation and of its gauge algebra has been proposed in \cite{GH}, in a parametrization related to the present one by redefinitions of the frame and of the parameter, and its agreement with the identification has been checked there through four derivatives; the cubic-order transformation and brackets given here are the data needed to extend that comparison to six derivatives.

The commutator can be organized as follows. Writing the transformation as $\delta E_{M}{}^{A}=E_{M}{}^{B}\Theta_{B}{}^{A}$ with $\Theta$ the antisymmetric generator whose diagonal components are $\Lambda$ and whose mixed component is $\Delta$, the fluxes and the flat derivatives transform as
\begin{align}
\delta F_{ABC}&=-3\,D_{[A}\Theta_{BC]}-3\,\Theta_{[A}{}^{D}F_{BC]D}\,,\qquad
\delta(D_{A}X)=-\Theta_{A}{}^{B}D_{B}X+D_{A}\delta X\,,
\end{align}
so that
\begin{align}
[\delta_{1},\delta_{2}]E_{M}{}^{A}&=-E_{M}{}^{B}\Theta_{12\,B}{}^{A}\,,\qquad
\Theta_{12}=-[\Theta_{1},\Theta_{2}]-\delta_{1}\Theta_{2}+\delta_{2}\Theta_{1}\,;
\end{align}
the variations act on the fluxes and derivatives inside $\Delta$ and produce the $\xi_{12}$-dependent terms, which are then recognized as the action of the generalized Lie derivative on the frame. At each order the difference between the two sides of \eqref{closure} is a combination of identities that hold for any frame, and we have verified that it vanishes through order $b^{3}$. The identities that enter are \eqref{ids} in the double space,
\begin{align}
&[D_{A},D_{B}]X=F_{AB}{}^{C}D_{C}X\,,\qquad
D_{[A}F_{BCD]}=\tfrac34\,F_{[AB}{}^{E}F_{CD]E}\,,\nonumber\\
&D^{C}X\,D_{C}Y=0\,,\qquad
D^{C}D_{C}X=F^{C}D_{C}X\,,
\label{idsdouble}
\end{align}
together with their derivatives, where the indices $C$, $E$ are summed over both sectors. The verification only requires the transformation \eqref{gGS3}, the variations of the fluxes and of the flat derivatives given above, and the brackets of appendix \ref{app:brackets}: the diagonal components of the commutator are the products \eqref{Sprod}, and the mixed components vanish with these identities.

\paragraph*{Reconstruction of the transformation.} The transformation is determined by a single contraction of the extended fluxes with the parameter,
\begin{equation}
T_{C\un a}=\frac{1}{g^{2}X_{R}}\,D_{C}\Gamma^{\ov{\cC}\ov{\cD}}\,\cF_{\un a\ov{\cC}\ov{\cD}}
=\frac{1}{g^{2}X_{R}}\Big[D_{C}\Gamma^{\ov c\ov d}\,\cF_{\un a\ov c\ov d}+2\,D_{C}\Gamma^{\ov c\ov\delta}\,\cF_{\un a\ov c\ov\delta}+D_{C}\Gamma^{\ov\gamma\ov\delta}\,\cF_{\un a\ov\gamma\ov\delta}\Big]\,,\qquad C=\un c,\ov c\,,
\label{Tdef}
\end{equation}
with the components of the fluxes given in \eqref{FabcGF}--\eqref{Fint}, those of the parameter in \eqref{GaugedFixedParametersMono}, and $\Gamma_{\ov c\ov d}=\Lambda_{\ov c\ov d}$. In terms of it, the transformation \eqref{exact}, the compensating transformation \eqref{Rcomp} and the transformation of the matrix $\chi$ that follows from \eqref{TransformationA} are
\begin{align}
\Delta_{\un b}{}^{\ov a}&=-(\chi^{-\frac12})_{\un b}{}^{\un c}\,T^{\ov a}{}_{\un c}\,,\qquad
R_{\un a\un b}=-T_{\un a\un c}\,(\chi^{-\frac12})^{\un c}{}_{\un b}\,,\nonumber\\
\delta\chi_{\un a\un b}&=(\chi^{\frac12})_{\un a}{}^{\un c}\,T_{\un c\un b}+(\chi^{\frac12})_{\un b}{}^{\un c}\,T_{\un c\un a}+\chi_{\un c\un b}\,\Gamma^{\un c}{}_{\un a}+\chi_{\un a\un c}\,\Gamma^{\un c}{}_{\un b}\,,
\label{TDelta}
\end{align}
up to generalized diffeomorphisms. The internal contractions in \eqref{Tdef} are reduced with \eqref{cyclicgeneral}, the unbarred parameter is written in terms of $\Lambda$ with \eqref{GammaLam}, and the result is a series $T=T^{(1)}+T^{(2)}+T^{(3)}+\dots$ in powers of $b$, with
\begin{equation}
T^{(1)}_{C\un a}=\frac b2\,D_{C}\Lambda^{\ov d\ov e}\,F_{\un a\ov d\ov e}\,.
\label{T1}
\end{equation}
From here on two kinds of superscripts appear: on the fluxes, on the matrix $\chi$ and on the gauge-invariant contractions the superscript counts derivatives (section \ref{sec:fluxexp}), while on $\Delta$, $T$, the brackets and $\cR^{(n,0)}$ it counts powers of $b$. By \eqref{TDelta} and \eqref{chiexp} the components with a barred index are related to the transformation by
\begin{equation}
T^{(2)}=-\Delta^{(2)}-\tfrac12\,\chi^{(2)}\Delta^{(1)}\,,\qquad
T^{(3)}=-\Delta^{(3)}-\tfrac12\,\chi^{(2)}\Delta^{(2)}-\big(\tfrac12\,\chi^{(4)}-\tfrac18\,\chi^{(2)}\chi^{(2)}\big)\Delta^{(1)}\,,
\label{T23}
\end{equation}
with $\chi^{(2)}$ and $\chi^{(4)}$ the terms of order $b$ and $b^{2}$ of the matrix $\chi$, given in \eqref{blocks1}, and the products taken as matrices in the unbarred indices, so that \eqref{gGS1} and appendix \ref{app:gs3} give them through cubic order. The components with an unbarred index enter the cubic transformation through $R$ and $\delta\chi$, for which they are needed through order $b^{2}$. In \eqref{Tdef} the index $C$ is carried only by the flat derivative that acts on the parameter, and neither the components \eqref{GaugedFixedParametersMono} nor the reduction of the internal contractions depend on it. Therefore the components with an unbarred index are given by the same expressions with the derivative $D_{\ov c}$ replaced by $D_{\un c}$,
\begin{equation}
T^{(1)}_{\un c\un a}=\frac b2\,D_{\un c}\Lambda^{\ov d\ov e}\,F_{\un a\ov d\ov e}\,,\qquad
T^{(2)}_{\un c\un a}=-\Big[\Delta^{(2)}{}_{\un a}{}^{\ov a}+\tfrac12\,\chi^{(2)}{}_{\un a}{}^{\un b}\,\Delta^{(1)}{}_{\un b}{}^{\ov a}\Big]_{D^{\ov a}\to D_{\un c}}\,,
\label{Tun}
\end{equation}
where in \eqref{gGS1} the index $\ov a$ appears only on a flat derivative. With \eqref{Tun}, the variation of $\chi$ in \eqref{TDelta} and the antisymmetric part of \eqref{GammaLam} give the unbarred component of the extended parameter through second order,
\begin{align}
\Gamma_{\un a\un b}={}&\Lambda_{\un a\un b}-T^{(1)}_{[\un a\un b]}-T^{(2)}_{[\un a\un b]}+\tfrac12\,\chi^{(2)}{}_{[\un a}{}^{\un c}\,T^{(1)}_{|\un c|\un b]}
+\tfrac14\Big(T^{(1)}_{(\un a\un c)}\,\chi^{(2)\un c}{}_{\un b}-\chi^{(2)}{}_{\un a}{}^{\un c}\,T^{(1)}_{(\un c\un b)}\Big)+O(b^{3})\,,
\label{Gamma2}
\end{align}
with symmetrizations and antisymmetrizations of weight one. The terms with the unbarred parameter without derivatives cancel, so that $\Gamma_{\un a\un b}-\Lambda_{\un a\un b}$ depends only on the derivatives of the barred parameter; at first order, $\Gamma_{\un a\un b}=\Lambda_{\un a\un b}-\frac b2\,D_{[\un a}\Lambda^{\ov d\ov e}\,F_{\un b]\ov d\ov e}$. The bi-parametric version of the construction \cite{BLM2}, in which both sectors are extended, can be treated along the same lines; we restrict ourselves here to the mono-parametric case.

\subsection{The action to cubic order}
\label{sec:action3}

In the previous subsections the exact identification \eqref{ident} was used to obtain the cubic-order corrections to the generalized Green--Schwarz transformation. We now use it to obtain the invariant eight-derivative couplings in the action. The starting point is the two-derivative action \eqref{ExtendAction} of the extended space. The perturbative expansion follows from the procedure of section \ref{sec:recursion}: one first splits the indices $\ov{\cA}=(\ov a,\ov\alpha)$ and then rewrites the components of the fluxes of the extended space in terms of the fluxes of the double space and of the internal components of the extended frame. We find
\begin{equation}
S=\int dX\,e^{-2d}\,\Big(\cR^{(0,0)}+b\,\cR^{(1,0)}+b^{2}\,\cR^{(2,0)}+b^{3}\,\cR^{(3,0)}+O(b^{4})\Big)\,,
\label{S3}
\end{equation}
up to a field-independent constant, which is not fixed by duality and which we drop. Here $\cR^{(0,0)}$ is the generalized Ricci scalar \eqref{R0def}, $\cR^{(1,0)}$ is the Lagrangian of \cite{MN}, $\cR^{(2,0)}$ is the second-order Lagrangian obtained in \cite{BLM2}, which in the basis used here has $224$ terms and is given in appendix \ref{app:R2}, and $\cR^{(3,0)}$ is the main result of this section. It has $9688$ terms, with the distribution by number of fluxes and derivatives given in table \ref{tab:terms}, and is given in full, in a factorized form, in appendix \ref{app:actions}. The terms of $\cR^{(3,0)}$ with the most derivatives are of the form $D^{3}F\,D^{3}F$, with the structure of the square of the third derivative of the connection $F_{\un a\ov b\ov c}$, and the $277$ terms with no derivatives are products of eight fluxes, $29$ of which are built from the connection alone. At every order the action is built from the connection $F_{\un a\ov b\ov c}$ entering the identification, the covariant fluxes $F_{\un a\un b\un c}$ and $F_{\ov a\un b\un c}$, the dilaton fluxes and flat derivatives, and every one of its $9688$ terms contains at least two connection components; the covariant flux $F_{\ov a\ov b\ov c}$ of the extended sector does not appear.

\begin{table}[t]
\centering
\begin{tabular}{lccccccc}
\toprule
$(\#F,\#D)$ & $(2,6)$ & $(3,5)$ & $(4,4)$ & $(5,3)$ & $(6,2)$ & $(7,1)$ & $(8,0)$\\
\midrule
$\cR^{(3,0)}$ & $4$ & $123$ & $1231$ & $3144$ & $3536$ & $1373$ & $277$\\
\midrule
$(\#F,\#D)$ & $(2,4)$ & $(3,3)$ & $(4,2)$ & $(5,1)$ & $(6,0)$ & & \\
\midrule
$\cR^{(2,0)}$ & $3$ & $23$ & $98$ & $70$ & $30$ & & \\
\bottomrule
\end{tabular}
\caption{Number of terms of the second- and cubic-order Lagrangians by number of fluxes (the dilaton flux included) and of flat derivatives. The cubic one is given without the use of identities.}
\label{tab:terms}
\end{table}

Every term in the action is separately invariant under generalized diffeomorphisms and rigid $O(D,D)$ transformations. What fixes the couplings is the double Lorentz symmetry. Since this symmetry mixes different orders through the generalized Green--Schwarz transformation, invariance is achieved as
\begin{equation}
\delta_{\Lambda}\cR=0\,,
\label{invsum}
\end{equation}
up to total derivatives, where $\cR$ is the complete Lagrangian in \eqref{S3} and $\delta_{\Lambda}$ is the transformation \eqref{gGS3}, so that at each order in $b$ the variations of the terms of different orders cancel against each other. The invariance of \eqref{S3} under \eqref{gGS3} is inherited from the construction: the action and the transformation come from the same extended theory, this theory is invariant under the extended double Lorentz group, and the identification is preserved by this symmetry, which it maps to \eqref{gGS3}. After integrating by parts, the variation of the action takes the form
\begin{equation}
\int dX\,e^{-2d}\big(\cJ^{\un a\un b}\Lambda_{\un a\un b}+\cJ^{\ov a\ov b}\Lambda_{\ov a\ov b}\big)\,,
\label{Ndef}
\end{equation}
and invariance is the statement $\cJ=0$. At order $b^{3}$, $\cJ$ receives the contributions $\delta^{(0)}_{\Lambda}\cR^{(3,0)}$, $\delta^{(1)}_{\Lambda}\cR^{(2,0)}$, $\delta^{(2)}_{\Lambda}\cR^{(1,0)}$ and $\delta^{(3)}_{\Lambda}\cR^{(0,0)}$, where $\delta^{(k)}_{\Lambda}$ denotes the part of order $b^{k}$ of \eqref{gGS3}. At first and second order the explicit cancellation is known \cite{MN,BLM2}: $\cJ$ is a combination of the identities \eqref{idsdouble} and of the identities \eqref{dilids} in the double space,
\begin{equation}
2\,D_{[A}F_{B]}=-(D^{C}-F^{C})F_{ABC}\,,\qquad
2\,D^{C}F_{C}-F^{C}F_{C}+\frac16\,F^{CDE}F_{CDE}=0\,.
\label{dilidsdouble}
\end{equation}
At cubic order the variation contains, after the integrations by parts, of order $10^{6}$ terms; its explicit verification at this order is beyond our computational resources.

The eight-derivative NS-NS couplings of the heterotic string have recently been obtained from the T-duality constraint on the circle reduction, which fixes them up to one parameter identified with $\zeta(3)$ \cite{PAG}. The rational part of that result and \eqref{S3} should agree up to field redefinitions once the latter is parametrized in terms of the metric, the two-form and the dilaton, for which the formulation of the identification directly in supergravity variables \cite{BP}, so far available through order $\ap^{2}$, is the natural framework. In sections \ref{sec:vielbein} and \ref{sec:Bredef} we obtain the vielbein and the two-form of this parametrization, and in section \ref{sec:twoform} the action in terms of them up to field redefinitions, \eqref{LBdR}. The comparison with the couplings of \cite{PAG} then amounts to relating the two schemes, which we do not attempt here; the cosmological reduction of section \ref{sec:cosmo} is a partial version of it, since the cosmological coefficients are scheme-independent.

\subsection{Expansion of the extended frame and fluxes}
\label{sec:fluxexp}

The Lagrangians $\cR^{(n,0)}$ in \eqref{S3} are the terms of the expansion of the two-derivative Lagrangian \eqref{fluxaction} of the extended space, and the expansion can be organized so that they are reconstructed from a small number of objects: the unbarred components of the extended frame and the extended fluxes with unbarred indices. These are the components that complement \eqref{FabcGF}--\eqref{Fint} in the action. As in section \ref{sec:review}, $\cF$ denotes the fluxes of the extended space and $F$ the fluxes of the double space, and each flat derivative acts on the object immediately to its right. Up to total derivatives, and with the second identity in \eqref{dilids}, whose constant is proportional to $\hat f_{\cM\cN\cP}\hat f^{\cM\cN\cP}$ and which we drop, the Lagrangian \eqref{fluxaction} of the extended space is
\begin{equation}
\cR=-2\,\cF_{\un a}\cF^{\un a}-\cF_{\ov a\un b\un c}\cF^{\ov a\un b\un c}-\cF_{\ov\alpha\un b\un c}\cF^{\ov\alpha\un b\un c}-\frac13\,\cF_{\un a\un b\un c}\cF^{\un a\un b\un c}\,.
\label{Run}
\end{equation}

\paragraph*{The extended frame.} By \eqref{FrameParameterizationMono}, the unbarred double-space components of the extended frame are $\cE_{M}{}^{\un a}=(\chi^{\frac12})^{\un a}{}_{\un b}\,E_{M}{}^{\un b}$, where now
\begin{equation}
\chi^{\frac12}=1+\tfrac12(\chi-1)-\tfrac18(\chi-1)^{2}+\tfrac1{16}(\chi-1)^{3}+O(b^{4})\,,
\label{chiexp3}
\end{equation}
with $\chi$ the matrix \eqref{chi}, so that $\chi-1$ is of order $b$. Besides this matrix, the fluxes with unbarred indices contain the gauge-invariant contractions
\begin{equation}
D_{C}\cE_{\tilde\mu\un a}\,\cE^{\tilde\mu}{}_{\un b}\,,\qquad
g\,f^{\tilde\mu\tilde\nu\tilde\rho}\,\cE_{\tilde\mu\un a}\cE_{\tilde\nu\un b}\cE_{\tilde\rho\un c}\,,\qquad
D_{C}\chi_{\un a\un b}=-D_{C}\cE_{\tilde\mu\un a}\,\cE^{\tilde\mu}{}_{\un b}-D_{C}\cE_{\tilde\mu\un b}\,\cE^{\tilde\mu}{}_{\un a}\,,
\label{WZdef}
\end{equation}
where $C=\un c,\ov c$ and the second contraction is totally antisymmetric. These are the contractions that appear in the flux decomposition of \cite{BLM2}.

\paragraph*{The extended fluxes.} Inserting the components of the extended frame in \eqref{fluxes} one finds, exactly in $b$,
\begin{align}
\cF_{\un a}&=(\chi^{\frac12})_{\un a}{}^{\un b}F_{\un b}-D^{\un b}(\chi^{\frac12})_{\un a\un b}\,,\label{Fa}\\
\cF_{\ov a\un b\un c}&=(\chi^{\frac12})_{\un b}{}^{\un d}(\chi^{\frac12})_{\un c}{}^{\un e}F_{\ov a\un d\un e}+D_{\ov a}(\chi^{\frac12})_{\un b}{}^{\un e}\,(\chi^{\frac12})_{\un c\un e}+D_{\ov a}\cE_{\tilde\mu\un b}\,\cE^{\tilde\mu}{}_{\un c}\,,\label{Fbarabc}\\
\cF_{\un a\un b\un c}&=(\chi^{\frac12})_{\un a}{}^{\un d}(\chi^{\frac12})_{\un b}{}^{\un e}(\chi^{\frac12})_{\un c}{}^{\un f}F_{\un d\un e\un f}+3\,(\chi^{\frac12})_{[\un a}{}^{\un d}\big(D_{|\un d|}(\chi^{\frac12})_{\un b}{}^{\un e}\,(\chi^{\frac12})_{\un c]\un e}+D_{|\un d|}\cE_{\tilde\mu\un b}\,\cE^{\tilde\mu}{}_{\un c]}\big)+g\,f^{\tilde\mu\tilde\nu\tilde\rho}\,\cE_{\tilde\mu\un a}\cE_{\tilde\nu\un b}\cE_{\tilde\rho\un c}\,,\label{Fabc}
\end{align}
where the antisymmetrization has weight one. The combination $D_{C}(\chi^{\frac12})_{\un b}{}^{\un e}(\chi^{\frac12})_{\un c\un e}+D_{C}\cE_{\tilde\mu\un b}\,\cE^{\tilde\mu}{}_{\un c}$ is antisymmetric in $\un b$, $\un c$ as a consequence of the last relation in \eqref{WZdef}. The components along the internal directions are
\begin{align}
\cF_{\ov\alpha\un b\un c}&=e^{\tilde\mu}{}_{\ov\alpha}\Big[(\Box^{\frac12})_{\tilde\mu}{}^{\tilde\nu}\,\Pi_{\tilde\nu\un b\un c}+\cE_{\tilde\mu}{}^{\un a}\,\Psi_{\un a\un b\un c}\Big]\,,\qquad
\Pi_{\tilde\mu\un b\un c}=(\chi^{\frac12})_{\un b}{}^{\un d}D_{\un d}\cE_{\tilde\mu\un c}-(\chi^{\frac12})_{\un c}{}^{\un d}D_{\un d}\cE_{\tilde\mu\un b}+g\,f_{\tilde\mu}{}^{\tilde\nu\tilde\rho}\,\cE_{\tilde\nu\un b}\cE_{\tilde\rho\un c}\,,\nonumber\\
\Psi_{\un a\un b\un c}&=-(\chi^{\frac12})_{\un b}{}^{\un d}(\chi^{\frac12})_{\un c}{}^{\un e}F_{\un a\un d\un e}-D_{\un a}(\chi^{\frac12})_{\un b}{}^{\un e}\,(\chi^{\frac12})_{\un c\un e}-D_{\un a}\cE_{\tilde\mu\un b}\,\cE^{\tilde\mu}{}_{\un c}-(\chi^{\frac12})_{\un b}{}^{\un d}D_{\un d}(\chi^{\frac12})_{\un c\un a}+(\chi^{\frac12})_{\un c}{}^{\un d}D_{\un d}(\chi^{\frac12})_{\un b\un a}\,,
\label{Fgauge}
\end{align}
with $\Box$ the matrix \eqref{chibox}. Since $\Box_{\tilde\mu\tilde\nu}=\kappa_{\tilde\mu\tilde\nu}-\cE_{\tilde\mu\un a}\cE_{\tilde\nu}{}^{\un a}$ and $(\Box^{\frac12})_{\tilde\mu}{}^{\tilde\nu}\,\cE_{\tilde\nu\un a}=\cE_{\tilde\mu\un b}\,(\chi^{\frac12})^{\un b}{}_{\un a}$, the square of \eqref{Fgauge} only contains gauge-invariant contractions. Moreover,
\begin{equation}
(\chi^{\frac12})_{\un a}{}^{\un e}\,\Psi_{\un e\un b\un c}=\Pi_{\tilde\mu\un b\un c}\,\cE^{\tilde\mu}{}_{\un a}-\cF_{\un a\un b\un c}\,,\qquad
\Pi_{\tilde\mu\un b\un c}\,\cE^{\tilde\mu}{}_{\un a}=(\chi^{\frac12})_{\un b}{}^{\un d}\,D_{\un d}\cE_{\tilde\mu\un c}\,\cE^{\tilde\mu}{}_{\un a}-(\chi^{\frac12})_{\un c}{}^{\un d}\,D_{\un d}\cE_{\tilde\mu\un b}\,\cE^{\tilde\mu}{}_{\un a}+g\,f^{\tilde\mu\tilde\nu\tilde\rho}\,\cE_{\tilde\mu\un a}\cE_{\tilde\nu\un b}\cE_{\tilde\rho\un c}\,,
\label{Psirel}
\end{equation}
so that
\begin{equation}
\cF_{\ov\alpha\un b\un c}\cF^{\ov\alpha\un b\un c}=\Pi_{\tilde\mu\un b\un c}\,\Pi^{\tilde\mu\un b\un c}+\Psi_{\un a\un b\un c}\Psi^{\un a\un b\un c}-\cF_{\un a\un b\un c}\cF^{\un a\un b\un c}\,,
\label{Fgauge2}
\end{equation}
and the Lagrangian \eqref{Run} becomes
\begin{equation}
\cR=-2\,\cF_{\un a}\cF^{\un a}-\cF_{\ov a\un b\un c}\cF^{\ov a\un b\un c}+\frac23\,\cF_{\un a\un b\un c}\cF^{\un a\un b\un c}-\Psi_{\un a\un b\un c}\Psi^{\un a\un b\un c}-\Pi_{\tilde\mu\un b\un c}\,\Pi^{\tilde\mu\un b\un c}\,.
\label{Rblocks}
\end{equation}
The last term is the only one that requires new gauge-invariant contractions. In terms of the field strength $\Xi_{\tilde\mu\un a\un b}=D_{\un a}\cE_{\tilde\mu\un b}-D_{\un b}\cE_{\tilde\mu\un a}+g\,f_{\tilde\mu}{}^{\tilde\nu\tilde\rho}\,\cE_{\tilde\nu\un a}\cE_{\tilde\rho\un b}$ it reads
\begin{align}
\Pi_{\tilde\mu\un b\un c}\,\Pi^{\tilde\mu\un b\un c}={}&\Xi_{\tilde\mu\un b\un c}\,\Xi^{\tilde\mu\un b\un c}+4\,(\chi^{\frac12}-1)^{\un b\un d}\,D_{\un d}\cE_{\tilde\mu\un c}\,\Xi^{\tilde\mu}{}_{\un b}{}^{\un c}\nonumber\\
&+2\,(\chi^{\frac12}-1)^{\un b\un d}(\chi^{\frac12}-1)_{\un b}{}^{\un e}\,D_{\un d}\cE_{\tilde\mu\un c}\,D_{\un e}\cE^{\tilde\mu\un c}-2\,(\chi^{\frac12}-1)^{\un b\un d}(\chi^{\frac12}-1)^{\un c\un e}\,D_{\un d}\cE_{\tilde\mu\un c}\,D_{\un e}\cE^{\tilde\mu}{}_{\un b}\,.
\label{PiPi}
\end{align}

\paragraph*{The expansion.} After the identification every gauge-invariant contraction is a function of the fluxes of the double space, given as a power series in $b$ by the exact rule \eqref{dsrule} below, which is the form that the relations \eqref{IndexDecomp1}--\eqref{bdef} of section \ref{sec:recursion} take for the contraction of two objects with an internal index. At leading order the vectors are the connection, and by \eqref{identimplicit}, \eqref{generators} and \eqref{bdef} the gauge-invariant contractions follow from the replacements
\begin{equation}
\cE_{\tilde\mu\un a}\to F_{\un a\ov b\ov c}\,,\qquad
U_{\tilde\mu}V^{\tilde\mu}\to\frac b2\,U_{\ov b\ov c}V^{\ov b\ov c}\,,\qquad
g\,f_{\tilde\mu}{}^{\tilde\nu\tilde\rho}\,U_{\tilde\nu}V_{\tilde\rho}\to-U_{\ov b}{}^{\ov d}V_{\ov d\ov c}+V_{\ov b}{}^{\ov d}U_{\ov d\ov c}\,,
\label{leadingrules}
\end{equation}
where the internal index is replaced by an antisymmetric pair of indices of $\ov H$.

Beyond the leading order, let $U_{\tilde\mu}$ and $V_{\tilde\mu}$ be two objects with an internal index, possibly with flat indices, and let $U_{\ov{\cA}\ov{\cB}}=-g\,U_{\tilde\mu}\,(t^{\tilde\mu})_{\ov{\cA}\ov{\cB}}$ be the antisymmetric matrix that \eqref{IndexRelation} associates to $U_{\tilde\mu}$. With $\ov{\cA}=(\ov a,\ov\alpha)$ we write its components as
\begin{equation}
U_{\ov a\ov b}\,,\qquad
U_{\ov a\ov\beta}=U_{\ov a\tilde\mu}\,e^{\tilde\mu}{}_{\ov\beta}\,,\qquad
U_{\ov\alpha\ov\beta}=e^{\tilde\mu}{}_{\ov\alpha}\,e^{\tilde\nu}{}_{\ov\beta}\,\big(g\,f_{\tilde\mu\tilde\nu}{}^{\tilde\lambda}\,U_{\tilde\lambda}+U'_{\tilde\mu\tilde\nu}\big)\,,
\label{dscomp}
\end{equation}
where the first term of the internal block is the adjoint action of $U_{\tilde\mu}$ and $U'_{\tilde\mu\tilde\nu}$ is the remainder. By \eqref{generators} the contraction of the two matrices is $g^{2}X_{R}\,U_{\tilde\mu}V^{\tilde\mu}$, and the purely adjoint part of its internal block is $g^{2}\,U_{\tilde\mu}V^{\tilde\mu}$. Moving the latter to the left-hand side gives
\begin{equation}
U_{\tilde\mu}V^{\tilde\mu}=\frac b2\,\Big[U_{\ov a\ov b}\,V^{\ov a\ov b}+2\,U_{\ov a\tilde\mu}\,V^{\ov a\tilde\mu}+g\,f^{\tilde\mu\tilde\nu\tilde\lambda}\,U'_{\tilde\mu\tilde\nu}\,V_{\tilde\lambda}+g\,f^{\tilde\mu\tilde\nu\tilde\lambda}\,V'_{\tilde\mu\tilde\nu}\,U_{\tilde\lambda}+U'_{\tilde\mu\tilde\nu}\,V'^{\tilde\mu\tilde\nu}\Big]\,,
\label{dsrule}
\end{equation}
with $b$ in \eqref{bdef}. This rule is exact, and $X_{R}$ enters only through $b$. It is recursive, because the right-hand side contains contractions of the same kind, but each of them is of higher order in $b$, so that a finite number of steps gives any contraction to a given order. Three kinds of objects are needed. For $U_{\tilde\mu}=\cE_{\tilde\mu\un a}$ the matrix is $\cF_{\un a\ov{\cB}\ov{\cC}}$ by \eqref{ident}, and its components \eqref{dscomp} are the fluxes \eqref{FabcGF}, \eqref{FabgammaGF} and \eqref{Fint}. The remainder $U'_{\tilde\mu\tilde\nu}$ is \eqref{Fint} minus the plain adjoint action $g\,f_{\tilde\mu\tilde\nu}{}^{\tilde\lambda}\,\cE_{\tilde\lambda\un a}$, so that it contains the difference between the first term of \eqref{Fint}, in which the adjoint action is multiplied by two factors of $\Box^{\frac12}$, and the plain one. The components of $D_{C}U_{\tilde\mu}$ are the derivatives of the components of $U_{\tilde\mu}$. The matrix of $g\,f_{\tilde\mu}{}^{\tilde\nu\tilde\rho}\,U_{\tilde\nu}V_{\tilde\rho}$ is minus the commutator of the matrices of $U_{\tilde\mu}$ and $V_{\tilde\mu}$, that is, $V_{\ov{\cA}}{}^{\ov{\cC}}\,U_{\ov{\cC}\ov{\cB}}-U_{\ov{\cA}}{}^{\ov{\cC}}\,V_{\ov{\cC}\ov{\cB}}$, and its components follow by splitting the contracted index. The matrices $\chi^{\frac12}$ and $\Box^{\frac12}$ that appear in these components are functions of $\cE_{\tilde\mu\un a}\,\cE^{\tilde\mu}{}_{\un b}$, which is again a contraction of this kind. Since all the gauge-invariant contractions of \eqref{WZdef}, \eqref{Fgauge} and \eqref{PiPi} are contractions of $\cE_{\tilde\mu\un a}$, of its flat derivatives and of $g\,f_{\tilde\mu}{}^{\tilde\nu\tilde\rho}\,\cE_{\tilde\nu\un b}\cE_{\tilde\rho\un c}$, the rule \eqref{dsrule} determines them to any order, and its first step is \eqref{leadingrules}. The expressions obtained in this way hold for any dimension, and no identity of the double space is used. In the supergravity variables the same rule is \eqref{covrule}.

As in \cite{LNR}, we denote by a superscript $(n)$ the term with $n$ derivatives in the expansion of an object of the extended space, counting each flux of the double space as one derivative. The powers of $b$ are included: a term with $2k$, $2k+1$ or $2k+2$ derivatives of the objects below is of order $b^{k}$. The matrix $\chi$ and the gauge-invariant contractions are
\begin{align}
\chi_{\un a\un b}&=P_{\un a\un b}+\chi^{(2)}_{\un a\un b}+\chi^{(4)}_{\un a\un b}+\chi^{(6)}_{\un a\un b}+\dots\,,\qquad \chi^{(2)}_{\un a\un b}=-\frac b2\,F_{\un a\ov c\ov d}F_{\un b}{}^{\ov c\ov d}\,,\nonumber\\
D_{C}\cE_{\tilde\mu\un a}\,\cE^{\tilde\mu}{}_{\un b}&=\frac b2\,D_{C}F_{\un a\ov c\ov d}\,F_{\un b}{}^{\ov c\ov d}+\big[D_{C}\cE_{\tilde\mu\un a}\,\cE^{\tilde\mu}{}_{\un b}\big]^{(5)}+\big[D_{C}\cE_{\tilde\mu\un a}\,\cE^{\tilde\mu}{}_{\un b}\big]^{(7)}+\dots\,,\nonumber\\
g\,f^{\tilde\mu\tilde\nu\tilde\rho}\,\cE_{\tilde\mu\un a}\cE_{\tilde\nu\un b}\cE_{\tilde\rho\un c}&=b\,F_{\un a\ov d\ov e}F_{\un b}{}^{\ov e}{}_{\ov f}F_{\un c}{}^{\ov f\ov d}+\big[g\,f^{\tilde\mu\tilde\nu\tilde\rho}\,\cE_{\tilde\mu\un a}\cE_{\tilde\nu\un b}\cE_{\tilde\rho\un c}\big]^{(5)}+\big[g\,f^{\tilde\mu\tilde\nu\tilde\rho}\,\cE_{\tilde\mu\un a}\cE_{\tilde\nu\un b}\cE_{\tilde\rho\un c}\big]^{(7)}+\dots\,,\nonumber\\
\Xi_{\tilde\mu\un b\un c}\,\Xi^{\tilde\mu\un b\un c}&=\frac b2\,\Phi_{\un b\un c\ov d\ov e}\,\Phi^{\un b\un c\ov d\ov e}+\big[\Xi_{\tilde\mu\un b\un c}\,\Xi^{\tilde\mu\un b\un c}\big]^{(6)}+\big[\Xi_{\tilde\mu\un b\un c}\,\Xi^{\tilde\mu\un b\un c}\big]^{(8)}+\dots\,,\nonumber\\
D_{\un a}\cE_{\tilde\mu\un c}\,\Xi^{\tilde\mu}{}_{\un b}{}^{\un c}&=\frac b2\,D_{\un a}F_{\un c\ov d\ov e}\,\Phi_{\un b}{}^{\un c\ov d\ov e}+\big[D_{\un a}\cE_{\tilde\mu\un c}\,\Xi^{\tilde\mu}{}_{\un b}{}^{\un c}\big]^{(6)}+\dots\,,\nonumber\\
D_{\un a}\cE_{\tilde\mu\un b}\,D_{\un c}\cE^{\tilde\mu}{}_{\un d}&=\frac b2\,D_{\un a}F_{\un b\ov e\ov f}\,D_{\un c}F_{\un d}{}^{\ov e\ov f}+\dots\,,
\label{blocks1}
\end{align}
with $\Phi_{\un a\un b\ov c\ov d}=D_{\un a}F_{\un b\ov c\ov d}-D_{\un b}F_{\un a\ov c\ov d}-F_{\un a\ov c}{}^{\ov e}F_{\un b\ov e\ov d}+F_{\un b\ov c}{}^{\ov e}F_{\un a\ov e\ov d}$. The terms of order $b^{2}$ are given in appendix \ref{app:blocks} and those of order $b^{3}$ in appendix \ref{app:blocks3}.

\paragraph*{The expansion of the fluxes.} The extended fluxes are then expanded in the number of derivatives, as in \cite{LNR},
\begin{align}
\cF_{\un a}&=F_{\un a}+F^{(3)}_{\un a}+F^{(5)}_{\un a}+F^{(7)}_{\un a}+\dots\,, &
\cF_{\un a\ov b\ov c}&=F_{\un a\ov b\ov c}+F^{(3)}_{\un a\ov b\ov c}+F^{(5)}_{\un a\ov b\ov c}+\dots\,,\nonumber\\
\cF_{\ov a\un b\un c}&=F_{\ov a\un b\un c}+F^{(3)}_{\ov a\un b\un c}+F^{(5)}_{\ov a\un b\un c}+F^{(7)}_{\ov a\un b\un c}+\dots\,, &
\cF_{\un a\un b\un c}&=F_{\un a\un b\un c}+F^{(3)}_{\un a\un b\un c}+F^{(5)}_{\un a\un b\un c}+F^{(7)}_{\un a\un b\un c}+\dots\,,
\label{fluxnum}
\end{align}
where $F^{(2k+1)}$ is the term with $2k+1$ derivatives of \eqref{FabcGF} and \eqref{Fa}--\eqref{Fabc}, of order $b^{k}$. The cubic action requires the fluxes with unbarred indices up to $F^{(7)}$. The dilaton flux and the connection only contain the extended frame,
\begin{equation}
F^{(2k+1)}_{\un a}=(\chi^{\frac12})^{(2k)}{}_{\un a}{}^{\un b}\,F_{\un b}-D^{\un b}(\chi^{\frac12})^{(2k)}{}_{\un a\un b}\,,\qquad
F^{(2k+1)}_{\un a\ov b\ov c}=(\chi^{\frac12})^{(2k)}{}_{\un a}{}^{\un e}\,F_{\un e\ov b\ov c}\,,
\label{Fodd}
\end{equation}
where, by \eqref{chiexp3},
\begin{align}
(\chi^{\frac12})^{(2)}&=\tfrac12\,\chi^{(2)}\,,\qquad
(\chi^{\frac12})^{(4)}=\tfrac12\,\chi^{(4)}-\tfrac18\,\chi^{(2)}\chi^{(2)}\,,\nonumber\\
(\chi^{\frac12})^{(6)}&=\tfrac12\,\chi^{(6)}-\tfrac18\big(\chi^{(2)}\chi^{(4)}+\chi^{(4)}\chi^{(2)}\big)+\tfrac1{16}\,\chi^{(2)}\chi^{(2)}\chi^{(2)}\,,
\label{chihalf}
\end{align}
with the products taken as matrices in the unbarred indices. The fluxes $F^{(2k+1)}_{\ov a\un b\un c}$ and $F^{(2k+1)}_{\un a\un b\un c}$ are the terms with $2k+1$ derivatives of \eqref{Fbarabc} and \eqref{Fabc}, which contain in addition the two contractions \eqref{WZdef} with up to $2k+1$ derivatives. With three derivatives,
\begin{align}
F^{(3)}_{\un a}&=-\frac b4\,F_{\un a\ov c\ov d}F^{\un b\ov c\ov d}\,F_{\un b}+\frac b4\,D^{\un b}\big(F_{\un a\ov c\ov d}F_{\un b}{}^{\ov c\ov d}\big)\,,\nonumber\\
F^{(3)}_{\un a\ov b\ov c}&=-\frac b4\,F_{\un a\ov d\ov e}F^{\un f\ov d\ov e}\,F_{\un f\ov b\ov c}\,,\nonumber\\
F^{(3)}_{\ov a\un b\un c}&=\frac b2\,\Big(D_{\ov a}F_{[\un b}{}^{\ov e\ov f}+F^{\un d\ov e\ov f}F_{\ov a\un d[\un b}\Big)F_{\un c]\ov e\ov f}\,,\nonumber\\
F^{(3)}_{\un a\un b\un c}&=\frac{3b}{2}\,\Big(D_{[\un a}F_{\un b}{}^{\ov e\ov f}-\frac12\,F_{\un d[\un a\un b}F^{\un d\ov e\ov f}\Big)F_{\un c]\ov e\ov f}+b\,F_{\un a\ov d\ov e}F_{\un b}{}^{\ov e}{}_{\ov f}F_{\un c}{}^{\ov f\ov d}\,,
\label{fluxes1}
\end{align}
which have the structure of the first-order fluxes of \cite{LNR}. The components along the internal directions enter the action through their square \eqref{Fgauge2}, whose expansion starts with four derivatives,
\begin{equation}
\cF_{\ov\alpha\un b\un c}\cF^{\ov\alpha\un b\un c}=\frac b2\,F^{(2)}_{\un b\un c\ov d\ov e}\,F^{(2)\un b\un c\ov d\ov e}+\big[\cF_{\ov\alpha\un b\un c}\cF^{\ov\alpha\un b\un c}\big]^{(6)}+\big[\cF_{\ov\alpha\un b\un c}\cF^{\ov\alpha\un b\un c}\big]^{(8)}+\dots\,,\qquad
F^{(2)}_{\un b\un c\ov d\ov e}=\Phi_{\un b\un c\ov d\ov e}-F_{\un b\un c}{}^{\un a}\,F_{\un a\ov d\ov e}\,.
\label{F2def}
\end{equation}
Here $F^{(2)}_{\un b\un c\ov d\ov e}$ is the leading term of \eqref{Fgauge} with the replacements \eqref{leadingrules}, that is, of the internal components with the internal index converted into a pair of indices of $\ov H$, and the terms with six and eight derivatives follow from \eqref{Fgauge2} and \eqref{PiPi}.

\paragraph*{The fluxes with five and seven derivatives.} The terms of \eqref{Fbarabc}, \eqref{Fabc} and \eqref{Fgauge} with a given number of derivatives follow by inserting \eqref{chihalf} and the expansion of the contractions \eqref{WZdef}. By the last relation in \eqref{WZdef}, the part of $D_{C}(\chi^{\frac12})_{\un b}{}^{\un e}\,(\chi^{\frac12})_{\un c\un e}$ that is symmetric in $\un b$, $\un c$ cancels against that of $D_{C}\cE_{\tilde\mu\un b}\,\cE^{\tilde\mu}{}_{\un c}$, so that only the antisymmetric parts of both remain. For the fluxes with one barred index we find
\begin{align}
F^{(5)}_{\ov a\un b\un c}={}&2\,(\chi^{\frac12})^{(4)}{}_{[\un b}{}^{\un d}\,F_{\ov a|\un d|\un c]}+(\chi^{\frac12})^{(2)}{}_{\un b}{}^{\un d}\,(\chi^{\frac12})^{(2)}{}_{\un c}{}^{\un e}\,F_{\ov a\un d\un e}+D_{\ov a}(\chi^{\frac12})^{(2)}{}_{[\un b}{}^{\un e}\,(\chi^{\frac12})^{(2)}{}_{\un c]\un e}+\big[D_{\ov a}\cE_{\tilde\mu[\un b}\,\cE^{\tilde\mu}{}_{\un c]}\big]^{(5)}\,,\nonumber\\
F^{(7)}_{\ov a\un b\un c}={}&2\,(\chi^{\frac12})^{(6)}{}_{[\un b}{}^{\un d}\,F_{\ov a|\un d|\un c]}+2\,(\chi^{\frac12})^{(4)}{}_{[\un b}{}^{\un d}\,(\chi^{\frac12})^{(2)}{}_{\un c]}{}^{\un e}\,F_{\ov a\un d\un e}\nonumber\\
&+D_{\ov a}(\chi^{\frac12})^{(4)}{}_{[\un b}{}^{\un e}\,(\chi^{\frac12})^{(2)}{}_{\un c]\un e}+D_{\ov a}(\chi^{\frac12})^{(2)}{}_{[\un b}{}^{\un e}\,(\chi^{\frac12})^{(4)}{}_{\un c]\un e}+\big[D_{\ov a}\cE_{\tilde\mu[\un b}\,\cE^{\tilde\mu}{}_{\un c]}\big]^{(7)}\,,
\label{F57bar}
\end{align}
and for the fluxes with three unbarred indices
\begin{align}
F^{(5)}_{\un a\un b\un c}={}&3\,(\chi^{\frac12})^{(4)}{}_{[\un a}{}^{\un d}\,F_{|\un d|\un b\un c]}+3\,(\chi^{\frac12})^{(2)}{}_{[\un a}{}^{\un d}\,(\chi^{\frac12})^{(2)}{}_{\un b}{}^{\un e}\,F_{|\un d\un e|\un c]}+3\,D_{[\un a}(\chi^{\frac12})^{(2)}{}_{\un b}{}^{\un e}\,(\chi^{\frac12})^{(2)}{}_{\un c]\un e}\nonumber\\
&+3\,\big[D_{[\un a}\cE_{\tilde\mu\un b}\,\cE^{\tilde\mu}{}_{\un c]}\big]^{(5)}+3\,(\chi^{\frac12})^{(2)}{}_{[\un a}{}^{\un d}\,\big[D_{|\un d|}\cE_{\tilde\mu\un b}\,\cE^{\tilde\mu}{}_{\un c]}\big]^{(3)}+\big[g\,f^{\tilde\mu\tilde\nu\tilde\rho}\,\cE_{\tilde\mu\un a}\cE_{\tilde\nu\un b}\cE_{\tilde\rho\un c}\big]^{(5)}\,,\nonumber\\
F^{(7)}_{\un a\un b\un c}={}&3\,(\chi^{\frac12})^{(6)}{}_{[\un a}{}^{\un d}\,F_{|\un d|\un b\un c]}+6\,(\chi^{\frac12})^{(4)}{}_{[\un a}{}^{\un d}\,(\chi^{\frac12})^{(2)}{}_{\un b}{}^{\un e}\,F_{|\un d\un e|\un c]}\nonumber\\
&+(\chi^{\frac12})^{(2)}{}_{\un a}{}^{\un d}\,(\chi^{\frac12})^{(2)}{}_{\un b}{}^{\un e}\,(\chi^{\frac12})^{(2)}{}_{\un c}{}^{\un f}\,F_{\un d\un e\un f}+3\,D_{[\un a}(\chi^{\frac12})^{(4)}{}_{\un b}{}^{\un e}\,(\chi^{\frac12})^{(2)}{}_{\un c]\un e}+3\,D_{[\un a}(\chi^{\frac12})^{(2)}{}_{\un b}{}^{\un e}\,(\chi^{\frac12})^{(4)}{}_{\un c]\un e}\nonumber\\
&+3\,\big[D_{[\un a}\cE_{\tilde\mu\un b}\,\cE^{\tilde\mu}{}_{\un c]}\big]^{(7)}+3\,(\chi^{\frac12})^{(2)}{}_{[\un a}{}^{\un d}\Big(D_{|\un d|}(\chi^{\frac12})^{(2)}{}_{\un b}{}^{\un e}\,(\chi^{\frac12})^{(2)}{}_{\un c]\un e}+\big[D_{|\un d|}\cE_{\tilde\mu\un b}\,\cE^{\tilde\mu}{}_{\un c]}\big]^{(5)}\Big)\nonumber\\
&+3\,(\chi^{\frac12})^{(4)}{}_{[\un a}{}^{\un d}\,\big[D_{|\un d|}\cE_{\tilde\mu\un b}\,\cE^{\tilde\mu}{}_{\un c]}\big]^{(3)}+\big[g\,f^{\tilde\mu\tilde\nu\tilde\rho}\,\cE_{\tilde\mu\un a}\cE_{\tilde\nu\un b}\cE_{\tilde\rho\un c}\big]^{(7)}\,,
\label{F57un}
\end{align}
where the antisymmetrizations have weight one and do not include the indices between vertical bars. In the same way, the object $\Psi_{\un a\un b\un c}$ of \eqref{Fgauge} is $\Psi_{\un a\un b\un c}=-F_{\un a\un b\un c}+\Psi^{(3)}_{\un a\un b\un c}+\Psi^{(5)}_{\un a\un b\un c}+\Psi^{(7)}_{\un a\un b\un c}+\dots$, with
\begin{align}
\Psi^{(3)}_{\un a\un b\un c}={}&-2\,(\chi^{\frac12})^{(2)}{}_{[\un b}{}^{\un d}\,F_{\un a|\un d|\un c]}-\big[D_{\un a}\cE_{\tilde\mu[\un b}\,\cE^{\tilde\mu}{}_{\un c]}\big]^{(3)}-2\,D_{[\un b}(\chi^{\frac12})^{(2)}{}_{\un c]\un a}\,,\nonumber\\
\Psi^{(5)}_{\un a\un b\un c}={}&-2\,(\chi^{\frac12})^{(4)}{}_{[\un b}{}^{\un d}\,F_{\un a|\un d|\un c]}-(\chi^{\frac12})^{(2)}{}_{\un b}{}^{\un d}\,(\chi^{\frac12})^{(2)}{}_{\un c}{}^{\un e}\,F_{\un a\un d\un e}-D_{\un a}(\chi^{\frac12})^{(2)}{}_{[\un b}{}^{\un e}\,(\chi^{\frac12})^{(2)}{}_{\un c]\un e}-\big[D_{\un a}\cE_{\tilde\mu[\un b}\,\cE^{\tilde\mu}{}_{\un c]}\big]^{(5)}\nonumber\\
&-2\,D_{[\un b}(\chi^{\frac12})^{(4)}{}_{\un c]\un a}-2\,(\chi^{\frac12})^{(2)}{}_{[\un b}{}^{\un d}\,D_{|\un d|}(\chi^{\frac12})^{(2)}{}_{\un c]\un a}\,,\nonumber\\
\Psi^{(7)}_{\un a\un b\un c}={}&-2\,(\chi^{\frac12})^{(6)}{}_{[\un b}{}^{\un d}\,F_{\un a|\un d|\un c]}-2\,(\chi^{\frac12})^{(4)}{}_{[\un b}{}^{\un d}\,(\chi^{\frac12})^{(2)}{}_{\un c]}{}^{\un e}\,F_{\un a\un d\un e}\nonumber\\
&-D_{\un a}(\chi^{\frac12})^{(4)}{}_{[\un b}{}^{\un e}\,(\chi^{\frac12})^{(2)}{}_{\un c]\un e}-D_{\un a}(\chi^{\frac12})^{(2)}{}_{[\un b}{}^{\un e}\,(\chi^{\frac12})^{(4)}{}_{\un c]\un e}-\big[D_{\un a}\cE_{\tilde\mu[\un b}\,\cE^{\tilde\mu}{}_{\un c]}\big]^{(7)}\nonumber\\
&-2\,D_{[\un b}(\chi^{\frac12})^{(6)}{}_{\un c]\un a}-2\,(\chi^{\frac12})^{(2)}{}_{[\un b}{}^{\un d}\,D_{|\un d|}(\chi^{\frac12})^{(4)}{}_{\un c]\un a}-2\,(\chi^{\frac12})^{(4)}{}_{[\un b}{}^{\un d}\,D_{|\un d|}(\chi^{\frac12})^{(2)}{}_{\un c]\un a}\,,
\label{Psi357}
\end{align}
where the antisymmetrizations act on $\un b$, $\un c$. The terms with six and eight derivatives of the square \eqref{Fgauge2} are then, with \eqref{PiPi},
\begin{align}
\big[\cF_{\ov\alpha\un b\un c}\cF^{\ov\alpha\un b\un c}\big]^{(6)}={}&\big[\Xi_{\tilde\mu\un b\un c}\,\Xi^{\tilde\mu\un b\un c}\big]^{(6)}+4\,(\chi^{\frac12})^{(2)}{}^{\un b\un d}\,\big[D_{\un d}\cE_{\tilde\mu\un c}\,\Xi^{\tilde\mu}{}_{\un b}{}^{\un c}\big]^{(4)}\nonumber\\
&+\Psi^{(3)}_{\un a\un b\un c}\Psi^{(3)\un a\un b\un c}-F^{(3)}_{\un a\un b\un c}F^{(3)\un a\un b\un c}-2\,F^{\un a\un b\un c}\big(\Psi^{(5)}_{\un a\un b\un c}+F^{(5)}_{\un a\un b\un c}\big)\,,\nonumber\\
\big[\cF_{\ov\alpha\un b\un c}\cF^{\ov\alpha\un b\un c}\big]^{(8)}={}&\big[\Xi_{\tilde\mu\un b\un c}\,\Xi^{\tilde\mu\un b\un c}\big]^{(8)}+4\,(\chi^{\frac12})^{(2)}{}^{\un b\un d}\,\big[D_{\un d}\cE_{\tilde\mu\un c}\,\Xi^{\tilde\mu}{}_{\un b}{}^{\un c}\big]^{(6)}+4\,(\chi^{\frac12})^{(4)}{}^{\un b\un d}\,\big[D_{\un d}\cE_{\tilde\mu\un c}\,\Xi^{\tilde\mu}{}_{\un b}{}^{\un c}\big]^{(4)}\nonumber\\
&+2\,(\chi^{\frac12})^{(2)}{}^{\un b\un d}\,(\chi^{\frac12})^{(2)}{}_{\un b}{}^{\un e}\,\big[D_{\un d}\cE_{\tilde\mu\un c}\,D_{\un e}\cE^{\tilde\mu\un c}\big]^{(4)}-2\,(\chi^{\frac12})^{(2)}{}^{\un b\un d}\,(\chi^{\frac12})^{(2)}{}^{\un c\un e}\,\big[D_{\un d}\cE_{\tilde\mu\un c}\,D_{\un e}\cE^{\tilde\mu}{}_{\un b}\big]^{(4)}\nonumber\\
&+2\,\Psi^{(3)}_{\un a\un b\un c}\Psi^{(5)\un a\un b\un c}-2\,F^{(3)}_{\un a\un b\un c}F^{(5)\un a\un b\un c}-2\,F^{\un a\un b\un c}\big(\Psi^{(7)}_{\un a\un b\un c}+F^{(7)}_{\un a\un b\un c}\big)\,.
\label{FF68}
\end{align}
In these expressions $(\chi^{\frac12})^{(2k)}$ are the combinations \eqref{chihalf}, the terms of the contractions with three and four derivatives are the leading ones in \eqref{blocks1}, and those with more derivatives are given in appendices \ref{app:blocks} and \ref{app:blocks3}. Together with \eqref{Fodd} they are all the objects that enter \eqref{Rnum} below.

Inserting \eqref{fluxnum} and \eqref{F2def} in \eqref{Run} and collecting the terms with the same number of derivatives gives, up to total derivatives and the identities \eqref{idsdouble} and \eqref{dilidsdouble}, the form $-2\,F_{\un a}F^{\un a}-F_{\ov a\un b\un c}F^{\ov a\un b\un c}-\frac13\,F_{\un a\un b\un c}F^{\un a\un b\un c}$ of $\cR^{(0,0)}$ and
\begin{align}
b\,\cR^{(1,0)}={}&-4\,F^{\un a}F^{(3)}_{\un a}-2\,F^{\ov a\un b\un c}F^{(3)}_{\ov a\un b\un c}-\frac23\,F^{\un a\un b\un c}F^{(3)}_{\un a\un b\un c}-\frac b2\,F^{(2)}_{\un b\un c\ov d\ov e}\,F^{(2)\un b\un c\ov d\ov e}\,,\nonumber\\
b^{2}\,\cR^{(2,0)}={}&-4\,F^{\un a}F^{(5)}_{\un a}-2\,F^{(3)\un a}F^{(3)}_{\un a}-2\,F^{\ov a\un b\un c}F^{(5)}_{\ov a\un b\un c}-F^{(3)\ov a\un b\un c}F^{(3)}_{\ov a\un b\un c}\nonumber\\
&-\frac23\,F^{\un a\un b\un c}F^{(5)}_{\un a\un b\un c}-\frac13\,F^{(3)\un a\un b\un c}F^{(3)}_{\un a\un b\un c}-\big[\cF_{\ov\alpha\un b\un c}\cF^{\ov\alpha\un b\un c}\big]^{(6)}\,,\nonumber\\
b^{3}\,\cR^{(3,0)}={}&-4\,F^{\un a}F^{(7)}_{\un a}-4\,F^{(3)\un a}F^{(5)}_{\un a}-2\,F^{\ov a\un b\un c}F^{(7)}_{\ov a\un b\un c}-2\,F^{(3)\ov a\un b\un c}F^{(5)}_{\ov a\un b\un c}\nonumber\\
&-\frac23\,F^{\un a\un b\un c}F^{(7)}_{\un a\un b\un c}-\frac23\,F^{(3)\un a\un b\un c}F^{(5)}_{\un a\un b\un c}-\big[\cF_{\ov\alpha\un b\un c}\cF^{\ov\alpha\un b\un c}\big]^{(8)}\,.
\label{Rnum}
\end{align}
The first line has the structure of the four-derivative Lagrangian of \cite{LNR}.

The representative of $\cR^{(n,0)}$ obtained in this way is not the one of appendices \ref{app:R2} and \ref{app:actions}, which follow from the form \eqref{fluxaction}; the two representatives differ by total derivatives and by the identities. The Lagrangian $\cR^{(n,0)}$ requires the fluxes \eqref{fluxnum} up to $F^{(2n+1)}$ and the square of the internal components up to $2n+2$ derivatives. In $\cR^{(3,0)}$ the fluxes $F^{(7)}$ enter linearly, contracted with the fluxes of the double space, so that $\chi^{(6)}$ and the terms with seven derivatives of the two contractions \eqref{WZdef} enter linearly; $\Xi_{\tilde\mu\un b\un c}\,\Xi^{\tilde\mu\un b\un c}$ is needed up to eight derivatives, with its indices contracted as in \eqref{blocks1}, and the remaining two contractions in \eqref{PiPi} up to six and four derivatives respectively.

\section{The supergravity fields and the covariant form of the action}
\label{sec:sugra}

So far, the results of section \ref{sec:cubic} are written in terms of the generalized frame, on which the Lorentz group acts through the generalized Green--Schwarz transformation. In this section we write them in terms of fields on which it acts in the standard way. The inverse vielbein and the metric are components of the extended frame, and they are discussed in section \ref{sec:vielbein}. The remaining components give the three-form and a frame in which the Lorentz group acts linearly (section \ref{sec:covframe}), the redefinition of the two-form (section \ref{sec:Bredef}), and a form of the action in terms of covariant fields which is exact in $b$ and from which the dependence on the three-form can be read (section \ref{sec:twoform}).

\subsection{The supergravity vielbein}
\label{sec:vielbein}

The generalized Green--Schwarz transformation acts on all the components of the generalized frame. In the parametrization of the double space in terms of supergravity fields \cite{BLM2}, the components with an upper curved index contain the inverse vielbein, and the double Lorentz symmetry can be used to set
\begin{equation}
E^{\mu}{}_{\un a}=E^{\mu}{}_{\ov a}=\frac{1}{\sqrt2}\,\bar e^{\mu}{}_{a}\,,
\label{vielgauge}
\end{equation}
which leaves a single Lorentz group and identifies the barred and unbarred flat indices. As in \cite{BLM2}, we denote with a bar the component fields of the double frame, $\bar e^{\mu}{}_{a}$, $\bar g_{\mu\nu}$ and $\bar b_{\mu\nu}$, and without it the supergravity fields. When they appear together with supergravity fields, the objects of the double space are written with a single kind of flat index,
\begin{equation}
\bar\Lambda^{b}{}_{a}\equiv\Lambda^{\un b}{}_{\un a}\,,\qquad \Delta_{a}{}^{b}\equiv\Delta_{\un a}{}^{\ov b}\,,\qquad \chi_{ab}\equiv\chi_{\un a\un b}\,,\qquad \chi^{(2k)}_{ab}\equiv\chi^{(2k)}_{\un a\un b}\,,
\label{flatdict}
\end{equation}
and the indices on the left-hand sides are raised and lowered with $g_{ab}$. The bar on $\bar\Lambda^{b}{}_{a}$ refers to the fields of the double frame, as for $\bar e^{\mu}{}_{a}$, and not to the barred sector: it is the parameter of the unbarred one. The upper components of \eqref{gGSgeneral} give
\begin{equation}
\delta\bar e^{\mu}{}_{a}=L_{\xi}\bar e^{\mu}{}_{a}+\bar e^{\mu}{}_{b}\,\bar\Lambda^{b}{}_{a}-\bar e^{\mu}{}_{b}\,\Delta_{a}{}^{b}\,,\qquad \Delta_{a}{}^{b}=\Delta^{(1)}{}_{a}{}^{b}+\Delta^{(2)}{}_{a}{}^{b}+\Delta^{(3)}{}_{a}{}^{b}+\dots\,,
\label{vieltransf}
\end{equation}
where $L_{\xi}$ is the Lie derivative and the condition \eqref{vielgauge} fixes $\Lambda_{\un a\un b}$ in terms of $\Lambda_{\ov a\ov b}$ and $\Delta_{\un a\ov b}$. The field $\bar e^{\mu}{}_{a}$ is therefore not a Lorentz vector: its transformation contains the terms \eqref{gGS1} and \eqref{gGS3}, which depend on the fluxes and on the derivatives of the parameter. It is known that through second order these terms can be removed with a field redefinition \cite{MN,BLM2}. We now show that this is the case to all orders, and we give the redefinition explicitly.

The redefined field is a component of the extended frame. From \eqref{FrameParameterizationMono}, and since after the gauge fixing \eqref{gaugefixing} the matrix $\chi$ is non-trivial only in the unbarred sector,
\begin{equation}
\cE^{M}{}_{\un a}=E^{M}{}_{\un b}\,(\chi^{\frac12})^{\un b}{}_{\un a}\,,\qquad \chi_{\un a\un b}=P_{\un a\un b}-\cE_{\tilde\mu\un a}\,\cE^{\tilde\mu}{}_{\un b}\,.
\label{extcomp}
\end{equation}
The extended frame transforms covariantly, \eqref{TransformationExtended}. The parameters $\xi^{\tilde\mu}$ act on the components \eqref{extcomp} only through the term $\partial_{M}\xi^{\tilde\nu}\,\cE_{\tilde\nu}{}^{\un a}$, because nothing depends on the internal coordinates and the gaugings have only internal components. After the identification \eqref{ident} this term is written in terms of the Lorentz parameter and the fluxes, and
\begin{equation}
\delta\cE_{M}{}^{\un a}=\widehat{\cal L}_{\xi}\cE_{M}{}^{\un a}+\cE_{M}{}^{\un b}\,\Gamma_{\un b}{}^{\un a}+\frac{1}{g^{2}X_{R}}\,\partial_{M}\Gamma^{\ov{\cC}\ov{\cD}}\,\cF^{\un a}{}_{\ov{\cC}\ov{\cD}}\,.
\label{extcomptransf}
\end{equation}
This expression is exact. The last term is the only one that is not covariant, and it is proportional to $\partial_{M}$. Its components with an upper curved index contain the derivatives with respect to the dual coordinates, which vanish in the supergravity frame. Therefore
\begin{equation}
e^{\mu}{}_{a}\equiv\sqrt2\,\cE^{\mu}{}_{\un a}\,,\qquad
\delta e^{\mu}{}_{a}=L_{\xi}e^{\mu}{}_{a}+e^{\mu}{}_{b}\,\Lambda^{b}{}_{a}\,,\qquad \Lambda^{b}{}_{a}\equiv\Gamma^{\un b}{}_{\un a}\,,
\label{vielredef}
\end{equation}
to all orders: $e^{\mu}{}_{a}$ is a Lorentz vector. Its parameter $\Lambda^{b}{}_{a}$, which is the Lorentz parameter of the supergravity fields as in \cite{BLM2}, with its indices raised and lowered with $g_{ab}$, is related to $\bar\Lambda^{b}{}_{a}$ by the field-dependent redefinition \eqref{Lamredef}, \eqref{GammaLam}; by \eqref{extcomp}, the vielbein $e^{\mu}{}_{a}$ is $\bar e^{\mu}{}_{a}$ multiplied by the square root of $\chi$, see \eqref{frake}. The components of \eqref{extcomptransf} with a lower curved index do not vanish, and they give the Green--Schwarz transformation of the two-form, which cannot be removed; its form is discussed in section \ref{sec:Bredef}. In terms of the metric the redefinition is linear in $\chi$,
\begin{equation}
g^{\mu\nu}=-\bar e^{\mu a}\,\bar e^{\nu b}\,\chi_{ab}=\bar g^{\mu\nu}-\bar e^{\mu a}\,\bar e^{\nu b}\,\big(\chi^{(2)}_{ab}+\chi^{(4)}_{ab}+\chi^{(6)}_{ab}+\dots\big)\,,
\label{metricredef}
\end{equation}
with $\bar g^{\mu\nu}=\bar e^{\mu}{}_{a}g^{ab}\bar e^{\nu}{}_{b}$, and it is the statement that the extended generalized metric contains the metric of the supergravity with gauge fields \cite{HK}.

The explicit form of the redefinition follows from the expansion \eqref{blocks1} of $\chi$. In the gauge \eqref{vielgauge} the flat derivatives are $D_{\un a}=D_{\ov a}=\frac{1}{\sqrt2}D_{a}$ with $D_{a}=\bar e^{\mu}{}_{a}\partial_{\mu}$, and the mixed components of the fluxes are
\begin{equation}
F_{\un a\ov b\ov c}=-\frac{1}{\sqrt2}\,\omega^{(-)}_{abc}\,,\qquad F_{\ov a\un b\un c}=\frac{1}{\sqrt2}\,\omega^{(+)}_{abc}\,,\qquad
F_{\un a\un b\un c}=\frac{1}{\sqrt2}\big(2\,\omega^{(+)}_{[abc]}+\omega^{(-)}_{[abc]}\big)\,,
\label{omegapm}
\end{equation}
where $\omega^{(\pm)}_{abc}=\omega_{abc}\mp\frac12H_{abc}$ are the spin connections with torsion of the fields with a bar, antisymmetric in the last two indices, and $\omega^{(-)}$ is the connection that enters the identification. The spin connection is the one of \cite{BLM2}, $\omega_{\mu a}{}^{b}=\partial_{\mu}\bar e_{\nu}{}^{b}\,\bar e^{\nu}{}_{a}-\Gamma^{\rho}_{\mu\nu}\,\bar e_{\rho}{}^{b}\,\bar e^{\nu}{}_{a}$ with $\omega_{abc}=\bar e^{\mu}{}_{a}\,\omega_{\mu bc}$, so that $D_{\mu}V_{a}=\partial_{\mu}V_{a}+\omega_{\mu a}{}^{b}V_{b}$. The components with an odd number of unbarred indices have the opposite sign with respect to \cite{BLM2}, and so does $D_{\un a}$, because there the unbarred flat index is identified with the opposite sign in \eqref{vielgauge}; this is a constant rotation of the unbarred frame, and the expressions in the double space do not depend on it. We write \eqref{vielredef} as
\begin{equation}
e^{\mu}{}_{a}=\bar e^{\mu b}\big(g_{ba}+\mathfrak e_{ba}\big)\,,\qquad
\mathfrak e=-\tfrac12\,(\chi-P)-\tfrac18\,(\chi-P)^{2}-\tfrac{1}{16}\,(\chi-P)^{3}+\dots=b\,e_{(1)}+b^{2}\,e_{(2)}+b^{3}\,e_{(3)}+\dots\,,
\label{frake}
\end{equation}
where, in the products of the matrices $(\chi-P)_{ab}=\chi^{(2)}_{ab}+\chi^{(4)}_{ab}+\dots$ the indices are contracted with $g_{ab}$. The notation for the coefficients is the one of \cite{BLM2}; note that there the expansion is written in the opposite direction, with the fields of the double frame in terms of the supergravity ones, and with the powers of $b$ included in the coefficients. We find
\begin{equation}
e_{(1)ab}=\frac18\,\omega^{(-)}_{acd}\,\omega^{(-)}_{b}{}^{cd}\,,
\label{e1viel}
\end{equation}
which is the redefinition of \cite{MN}, and
\begin{align}
e_{(2)ab}={}&-\tfrac{1}{32}D_{c}\omega^{(-)}_{ade}\,D^{c}\omega^{(-)}_{b}{}^{ed}\,+\tfrac{1}{16}\omega^{(+)}_{cda}\,\omega^{(-)d}{}_{ef}\,D^{c}\omega^{(-)}_{b}{}^{fe}\,\nonumber\\
&+\tfrac{1}{16}\omega^{(-)}_{acd}\,\omega^{(-)}_{ef}{}^{c}\,D_{b}\omega^{(-)edf}\,-\tfrac{1}{8}\omega^{(-)}_{acd}\,\omega^{(-)}_{ef}{}^{c}\,D^{e}\omega^{(-)}_{b}{}^{df}\,\nonumber\\
&-\tfrac{1}{32}\omega^{(+)}_{cda}\,\omega^{(-)d}{}_{ef}\,\omega^{(-)}_{g}{}^{fe}\,\omega^{(+)cg}{}_{b}\,+\tfrac{3}{256}\omega^{(-)}_{acd}\,\omega^{(-)}_{e}{}^{dc}\,\omega^{(-)e}{}_{fg}\,\omega^{(-)}_{b}{}^{gf}\,\nonumber\\
&+\tfrac{1}{16}\omega^{(-)}_{acd}\,\omega^{(-)}_{e}{}^{d}{}_{f}\,\omega^{(-)ef}{}_{g}\,\omega^{(-)}_{b}{}^{gc}\,-\tfrac{1}{16}\omega^{(-)}_{acd}\,\omega^{(-)}_{e}{}^{d}{}_{f}\,\omega^{(-)e}{}_{g}{}^{c}\,\omega^{(-)}_{b}{}^{fg}\,\nonumber\\
&+\tfrac{1}{24}\omega^{(-)}_{acd}\,\omega^{(-)}_{e}{}^{d}{}_{f}\,\omega^{(-)}_{g}{}^{fc}\,\omega^{(+)}_{b}{}^{ge}\,+\tfrac{1}{12}\omega^{(-)}_{acd}\,\omega^{(-)}_{e}{}^{d}{}_{f}\,\omega^{(-)}_{g}{}^{fc}\,\omega^{(+)ge}{}_{b}\,\nonumber\\
&+\tfrac{1}{48}\omega^{(-)}_{acd}\,\omega^{(-)}_{e}{}^{d}{}_{f}\,\omega^{(-)}_{g}{}^{fc}\,\omega^{(-)}_{b}{}^{ge}\,+\tfrac{1}{24}\omega^{(-)}_{acd}\,\omega^{(-)}_{e}{}^{d}{}_{f}\,\omega^{(-)}_{g}{}^{fc}\,\omega^{(-)ge}{}_{b}\,+(a\leftrightarrow b)\,,\label{e2viel}
\end{align}
where the flat indices are raised and lowered with $g_{ab}$ and each derivative acts on the object to its right. The cubic term $e_{(3)ab}$ is given in appendix \ref{app:viel3}. The redefinitions of \cite{BLM2} are the first two orders of the inverse relation, $\bar e^{\mu}{}_{a}=e^{\mu b}\,(\chi^{-\frac12})_{ba}$, written in terms of the supergravity fields: with $\mathsf e=-\frac b8\,\omega_{acd}\,\omega_{b}{}^{cd}+\dots$ the matrix given there through second order, where $\omega_{abc}=e^{\mu}{}_{a}\,\hw_{\mu bc}$ at first order, we have checked that $(g+\mathsf e)(g+\mathfrak e)=g$ through order $b^{2}$, with no covariant terms and no Lorentz rotation left over. The redefinition is determined up to covariant terms. We have verified with \eqref{gGS1} and \eqref{gs3} that the inverse metric \eqref{metricredef} is invariant under the double Lorentz transformations through cubic order: at order $b^{3}$ the transformation $\Delta^{(3)}$ of the frame cancels against $\Delta^{(2)}$ acting on $\chi^{(2)}$, $\Delta^{(1)}$ acting on $\chi^{(4)}$ and the Lorentz variation of $\chi^{(6)}$.

\paragraph*{The transformation in supergravity variables.}\label{sec:deltasugra} In the gauge \eqref{vielgauge} the parameters of the two factors of the double Lorentz group are not independent. We write $\tilde\Lambda_{ab}\equiv\Lambda_{\ov a\ov b}$ for the barred one and $\Delta_{ab}\equiv\Delta_{a}{}^{c}\,g_{cb}$. The barred components of \eqref{gGSgeneral} with an upper curved index give $\delta\bar e^{\mu}{}_{a}=L_{\xi}\bar e^{\mu}{}_{a}+\bar e^{\mu b}\big(\tilde\Lambda_{ba}-\Delta_{ba}\big)$, and the comparison with \eqref{vieltransf} gives
\begin{equation}
\tilde\Lambda_{ab}=\bar\Lambda_{ab}+2\,\Delta_{[ab]}\,,
\label{Lamtilde}
\end{equation}
with $\bar\Lambda_{ab}=g_{ac}\,\bar\Lambda^{c}{}_{b}$. The parameter $\Lambda_{ab}$ of the supergravity vielbein \eqref{vielredef} lies between the two: by \eqref{Gamma2}, $\Lambda_{ab}=\bar\Lambda_{ab}+\Delta_{[ab]}+O(b^{2})=\tilde\Lambda_{ab}-\Delta_{[ab]}+O(b^{2})$, as in the expansions of \cite{BLM2}. The deformation $\Delta$ depends on $\tilde\Lambda_{ab}$. With \eqref{omegapm} and $D_{\un a}=D_{\ov a}=\frac{1}{\sqrt2}D_{a}$, the first two orders \eqref{gGS1} are
\begin{align}
\Delta^{(1)}{}_{b}{}^{a}={}&\frac b4\,\omega^{(-)}_{bcd}\,D^{a}\tilde\Lambda^{cd}\,,\nonumber\\
b^{-2}\,\Delta^{(2)}{}_{b}{}^{a}={}&-\tfrac{1}{8}D^{a}D_{c}\tilde\Lambda_{de}\,\omega^{(+)c}{}_{fb}\,\omega^{(-)fde}+\tfrac{1}{8}D^{a}D_{c}\tilde\Lambda_{de}\,D^{c}\omega^{(-)}_{b}{}^{de}\nonumber\\
&+\tfrac{1}{8}\omega^{(-)}_{bcd}\,\omega^{(-)}_{ef}{}^{d}\,\omega^{(-)e}{}_{g}{}^{f}\,D^{a}\tilde\Lambda^{gc}-\tfrac{1}{8}\omega^{(-)}_{bcd}\,\omega^{(-)}_{ef}{}^{d}\,\omega^{(-)e}{}_{g}{}^{c}\,D^{a}\tilde\Lambda^{gf}\nonumber\\
&-\tfrac{1}{12}\omega^{(-)}_{cde}\,D^{a}\tilde\Lambda^{d}{}_{f}\,\omega^{(+)}_{b}{}^{c}{}_{g}\,\omega^{(-)gfe}-\tfrac{1}{24}\omega^{(-)}_{cde}\,D^{a}\tilde\Lambda^{d}{}_{f}\,\omega^{(-)}_{b}{}^{c}{}_{g}\,\omega^{(-)gfe}\nonumber\\
&-\tfrac{1}{6}\omega^{(-)}_{cde}\,D^{a}\tilde\Lambda^{d}{}_{f}\,\omega^{(+)c}{}_{gb}\,\omega^{(-)gfe}-\tfrac{1}{12}\omega^{(-)}_{cde}\,D^{a}\tilde\Lambda^{d}{}_{f}\,\omega^{(-)c}{}_{gb}\,\omega^{(-)gfe}\nonumber\\
&-\tfrac{1}{8}\omega^{(-)}_{cde}\,D^{a}\tilde\Lambda^{d}{}_{f}\,D_{b}\omega^{(-)cfe}+\tfrac{1}{4}\omega^{(-)}_{cde}\,D^{a}\tilde\Lambda^{d}{}_{f}\,D^{c}\omega^{(-)}_{b}{}^{fe}\nonumber\\
&+\tfrac{1}{8}\omega^{(-)}_{bcd}\,D^{a}D_{e}\tilde\Lambda^{c}{}_{f}\,\omega^{(-)efd}+\tfrac{1}{8}\omega^{(-)}_{bcd}\,D_{e}\tilde\Lambda^{c}{}_{f}\,D^{a}\omega^{(-)efd}\,,
\label{Delta12sugra}
\end{align}
where the flat indices are raised and lowered with $g_{ab}$ and each derivative acts on the object to its right, and $\Delta^{(3)}{}_{b}{}^{a}$ is given in appendix \ref{app:gs3sugra}. In the parametrization \eqref{omegapm} the component $F_{\un a\un b\un c}$ is a combination of both connections, which is the origin of the terms with $\omega^{(+)}$ without a derivative. The dictionary between the conventions of \cite{BLM2} and the ones used here is given in table \ref{tab:conventions}. With it, \eqref{Delta12sugra} coincides term by term with $\Delta^{(1)}_{ab}$ and $\Delta^{(2)}_{ab}$ of \cite{BLM2} in the case in which only one of the two parameters of \cite{BLM2} is turned on.

\begin{table}[t]
\centering
\renewcommand{\arraystretch}{1.5}
\begin{tabular}{lll}
\toprule
 & \cite{BLM2} & This paper\\
\midrule
Flat derivatives & $D_{\un a}=-\frac{1}{\sqrt2}D_{a}$, $D_{\ov a}=\frac{1}{\sqrt2}D_{a}$ & $D_{\un a}=D_{\ov a}=\frac{1}{\sqrt2}D_{a}$\\
Connections with torsion & $\omega^{(\pm)}_{abc}=\omega_{abc}\pm\frac12H_{abc}$ & $\omega^{(\pm)}_{abc}=\omega_{abc}\mp\frac12H_{abc}$\\
$F_{\un a\ov b\ov c}$ & $\frac{1}{\sqrt2}\,\omega^{(+)}_{abc}$ & $-\frac{1}{\sqrt2}\,\omega^{(-)}_{abc}$\\
$F_{\ov a\un b\un c}$ & $\frac{1}{\sqrt2}\,\omega^{(-)}_{abc}$ & $\frac{1}{\sqrt2}\,\omega^{(+)}_{abc}$\\
$F_{\un a\un b\un c}$ & $-\frac{1}{\sqrt2}\big(2\,\omega^{(-)}_{[abc]}+\omega^{(+)}_{[abc]}\big)$ & $\frac{1}{\sqrt2}\big(2\,\omega^{(+)}_{[abc]}+\omega^{(-)}_{[abc]}\big)$\\
Lorentz parameters & $\ov\Lambda_{ab}$, $\un\Lambda_{ab}$ & $\tilde\Lambda_{ab}$, $-\bar\Lambda_{ab}$\\
Deformation & $\Delta_{ab}$ & $\Delta_{ba}$\\
Vielbein & $\bar e^{\mu}{}_{a}=e^{\mu b}\big(g_{ba}+e_{(1)ba}+\dots\big)$ & $e^{\mu}{}_{a}=\bar e^{\mu b}\big(g_{ba}+b\,e_{(1)ba}+\dots\big)$\\
Two-form & $\bar b_{\mu\nu}=b_{\mu\nu}+e_{\mu}{}^{a}e_{\nu}{}^{b}\big(b^{(1)}_{ab}+\dots\big)$ & $b_{\mu\nu}=\bar b_{\mu\nu}+e_{\mu}{}^{a}e_{\nu}{}^{b}\big(b^{2}\,b^{(2)}_{ab}+\dots\big)$\\
Closure & $[\delta_{1},\delta_{2}]=-\delta_{12}$ & $[\delta_{1},\delta_{2}]=-\delta_{12}$\\
\bottomrule
\end{tabular}
\caption{Dictionary between the conventions of \cite{BLM2} and the ones used here. In both cases $\omega_{abc}$ is the same spin connection. The differences in the signs come from the identification of the unbarred flat index with the opposite sign and from the labels of the two connections with torsion. In the lines of the Lorentz parameters and of the deformation the entries of the two columns are equal, and in the redefinitions the coefficients of \cite{BLM2} include the powers of the parameters.}
\label{tab:conventions}
\end{table}

\subsection{The three-form}
\label{sec:covframe}

\paragraph*{The three-form.} No field is added to those of the double space: the fields are the vielbein \eqref{vielredef}, the two-form and the dilaton. The two-form component of the extended frame is $\bar b_{\mu\nu}$, the two-form of the double frame. This follows from the mixed components of the unbarred projector, $2\,\cE^{\mu}{}_{\un a}\,\cE_{\nu}{}^{\un a}=g^{\mu\rho}\big(\bar g_{\rho\nu}+\bar b_{\rho\nu}\big)$: the symmetric part is \eqref{metricredef}, and the antisymmetric part shows that the two-form is not modified by the identification. Its field strength is $\bar H_{\mu\nu\rho}=3\,\partial_{[\mu}\bar b_{\nu\rho]}$.

The remaining components of the extended frame are the vectors $\cE_{\tilde\mu\un a}$ of section \ref{sec:fluxexp}, which after the identification \eqref{ident} are the projected fluxes $\cF_{\un a\ov{\cB}\ov{\cC}}$. They are functions of the double frame. In the supergravity expressions we write the adjoint index as $\alpha$, raised and lowered with $\kappa_{\alpha\beta}$, and we define
\begin{equation}
\fF_{\mu}{}^{\alpha}=\sqrt2\,e_{\mu}{}^{a}\,\cE^{\alpha}{}_{\un a}\,,\qquad
\fR_{\mu\nu}{}^{\alpha}=2\,\partial_{[\mu}\fF_{\nu]}{}^{\alpha}+g\,f^{\alpha}{}_{\beta\gamma}\,\fF_{\mu}{}^{\beta}\fF_{\nu}{}^{\gamma}\,,
\label{Acomp}
\end{equation}
where $e_{\mu}{}^{a}$ is the inverse of the vielbein \eqref{vielredef}. By \eqref{TransformationFProjected} $\fF_{\mu}{}^{\alpha}$ transforms as a connection of $\ov{\cH}$, and $\fR_{\mu\nu}{}^{\alpha}$ is its curvature. We stress that $\fF_{\mu}{}^{\alpha}$ is not an independent gauge field: it is a notation for the fluxes, as in \cite{BLM2}, and at leading order its Lorentz components are the torsionful spin connection. In terms of it the three-form that appears in the action is
\begin{equation}
\hat H_{\mu\nu\rho}=\bar H_{\mu\nu\rho}-3\,\kappa_{\alpha\beta}\,\fF_{[\mu}{}^{\alpha}\,\partial_{\nu}\fF_{\rho]}{}^{\beta}-g\,f_{\alpha\beta\gamma}\,\fF_{\mu}{}^{\alpha}\fF_{\nu}{}^{\beta}\fF_{\rho}{}^{\gamma}\,,
\label{Hhatexact}
\end{equation}
which has the form of the three-form of the supergravity with gauge fields \cite{HK}, with $\fF_{\mu}{}^{\alpha}$ in the place of the gauge field. It only contains the matrix $\chi_{\un a\un b}$ and the contractions \eqref{WZdef}, so it is a function of the fields of the double space, known through order $b^{3}$ from the expansions \eqref{blocks1}. The last two terms are the Chern--Simons terms of the connection $\fF_{\mu}{}^{\alpha}$, and at leading order they are $\frac{3b}{2}$ times the Lorentz Chern--Simons terms of $\omega^{(-)}$, in the normalization of \eqref{HhatB}. The three-form \eqref{Hhatexact} is invariant under the generalized Green--Schwarz transformations to all orders: $\hat H_{abc}=e^{\mu}{}_{a}e^{\nu}{}_{b}e^{\rho}{}_{c}\hat H_{\mu\nu\rho}$ is a Lorentz tensor. The two-form $\bar b_{\mu\nu}$ is not: by the components of \eqref{extcomptransf} with a lower curved index its transformation contains the parameters of $\ov{\cH}$ contracted with $\fF_{\mu}{}^{\alpha}$, with terms of all orders in $b$. In section \ref{sec:Bredef} we show that this transformation differs from the Green--Schwarz transformation of the Lorentz group by a field redefinition, and we give the redefinition.

\paragraph*{The frame $\mathring\cE$.} The gauge fixing \eqref{gaugefixing} is adapted to the expansion in $b$, but the Lorentz group does not act linearly on it: the parameters $\Gamma_{\ov\alpha\ov a}$ in \eqref{GaugedFixedParametersMono} do not vanish, and they are the origin of the non-covariant terms in the transformations of the fields with a bar. The parametrization of the extended generalized metric in terms of the metric, the two-form and the vectors \cite{HK} singles out another frame for the barred sector, $\mathring\cE_{\cM}{}^{\ov{\cA}}$. Its components with an upper curved index are $\mathring\cE^{\mu}{}_{\ov a}=\frac{1}{\sqrt2}\,e^{\mu}{}_{a}$ and $\mathring\cE^{\mu}{}_{\ov\alpha}=0$, it is preserved by the Lorentz group and by $\cK$ with $\Gamma_{\ov\alpha\ov a}=0$, and it is related to the frame of section \ref{sec:review} by an element of $\ov{\cH}$,
\begin{equation}
\begin{aligned}
\cE_{\cM}{}^{\ov{\cA}}&=\mathring\cE_{\cM}{}^{\ov{\cB}}\,U_{\ov{\cB}}{}^{\ov{\cA}}\,,\\
U_{\ov b}{}^{\ov a}&=(\chi^{-\frac12})_{b}{}^{a}\,,\qquad
U_{\ov b}{}^{\ov\alpha}=-(\chi^{-\frac12})_{b}{}^{c}\,\cE_{c}{}^{\alpha}\,,\qquad
U_{\ov\beta}{}^{\ov a}=\cE_{c\beta}\,(\chi^{-\frac12})^{ca}\,,\qquad
U_{\ov\beta}{}^{\ov\alpha}=(\Box^{-\frac12})_{\beta}{}^{\alpha}\,,
\end{aligned}
\label{Urot}
\end{equation}
where $\cE_{a\alpha}=\cE_{\tilde\mu\un a}\,e^{\tilde\mu}{}_{\ov\alpha}$, the flat indices of the two sectors are identified as in \eqref{vielgauge} and raised and lowered with $g_{ab}$, the internal ones with $\kappa_{\alpha\beta}$, $(\chi^{-\frac12})_{a}{}^{b}$ is the power of $\chi^{a}{}_{b}=-g^{ac}\chi_{cb}=\delta^{a}_{b}+\cE^{a}{}_{\alpha}\cE_{b}{}^{\alpha}$, with $\chi_{ab}$ in \eqref{chi}, and $(\Box^{-\frac12})_{\alpha}{}^{\beta}$ that of $\Box_{\alpha}{}^{\beta}=\delta_{\alpha}^{\beta}+\cE_{c\alpha}\cE^{c\beta}$, the components of \eqref{chibox} along $e^{\tilde\mu}{}_{\ov\alpha}$. The unbarred components of the frame are the same in the two frames. In the frame $\mathring\cE$ the fluxes $\cF_{\un a\ov{\cB}\ov{\cC}}$ have the following components: the Lorentz ones are the torsionful spin connection of the covariant fields, the mixed ones are the curvature $\fR_{\mu\nu}{}^{\alpha}$, and the internal ones are the adjoint action of $\fF_{\mu}{}^{\alpha}$,
\begin{equation}
\sqrt2\,e_{\mu}{}^{a}\,\mathring\cF_{\un a\ov b\ov c}=-\hw_{\mu bc}\,,\qquad
\hw_{\mu ab}=\omega_{\mu ab}+\tfrac12\,\hat H_{\mu ab}\,,
\label{Omdef}
\end{equation}
with $\omega_{\mu ab}$ the spin connection of $e^{\mu}{}_{a}$. This is the torsionful connection of \cite{BLM2}, with the complete three-form as torsion. From here on $D_{\mu}$ denotes the covariant derivative with this connection, $D_{\mu}V_{a}=\partial_{\mu}V_{a}+\hw_{\mu a}{}^{b}V_{b}$, and no longer the one with the spin connection of the fields with a bar of section \ref{sec:vielbein}. We denote by
\begin{equation}
R^{(-)}_{\mu\nu ab}=2\,\partial_{[\mu}\hw_{\nu]ab}+2\,\hw_{[\mu|a}{}^{c}\,\hw_{|\nu]cb}
\label{Rtors}
\end{equation}
its curvature, for which $R^{(-)}_{abcd}=e^{\mu}{}_{a}e^{\nu}{}_{b}R^{(-)}_{\mu\nu cd}$ is
\begin{equation}
R^{(-)}_{abcd}=R_{abcd}+\tfrac12\big(\nabla_{a}\hat H_{bcd}-\nabla_{b}\hat H_{acd}\big)+\tfrac14\big(\hat H_{ace}\hat H_{b}{}^{e}{}_{d}-\hat H_{bce}\hat H_{a}{}^{e}{}_{d}\big)\,,
\label{Rtorsexp}
\end{equation}
with $R_{abcd}$ the Riemann tensor of $g_{\mu\nu}$, normalized so that the Ricci tensor $R_{ab}=R^{c}{}_{acb}$ is positive on spheres. The superscript $(-)$ distinguishes the curvature of the torsionful connection $\hw_{\mu ab}$ from the Riemann tensor.

Since $U_{\ov{\cA}}{}^{\ov{\cB}}$ is an element of $\ov{\cH}$, its inverse is $U^{\ov{\cB}}{}_{\ov{\cA}}$, with the indices raised and lowered with the metric of the extended barred space, and the connections of the two frames are related by
\begin{equation}
\cF_{\un a\ov{\cB}\ov{\cC}}=U^{\ov{\cD}}{}_{\ov{\cB}}\,U^{\ov{\cE}}{}_{\ov{\cC}}\,\mathring\cF_{\un a\ov{\cD}\ov{\cE}}+U^{\ov{\cD}}{}_{\ov{\cB}}\,\cD_{\un a}U_{\ov{\cD}\ov{\cC}}\,,
\label{Uconn}
\end{equation}
where the first index of $U_{\ov{\cA}}{}^{\ov{\cB}}$ refers to the frame $\mathring\cE$. By \eqref{ident} the left-hand side is $\fF_{\mu}{}^{\alpha}$, so the rotation \eqref{Urot} is the statement that $\fF_{\mu}{}^{\alpha}$ is, up to a transformation of $\ov{\cH}$, a connection whose components are Lorentz tensors and the torsionful spin connection. This has two consequences. The first one concerns the Chern--Simons terms in \eqref{Hhatexact}, which are not invariant: the rotation contributes to them, and it gives the redefinition of the two-form of section \ref{sec:Bredef}. The second one concerns the quantities that are invariant under $\ov{\cH}$: they do not depend on $U_{\ov{\cA}}{}^{\ov{\cB}}$, and they can be computed in the frame $\mathring\cE$, where every ingredient is a Lorentz tensor; it gives the covariant form of the action of section \ref{sec:twoform}. Both use the components in the frame $\mathring\cE$. Let $X^{\alpha}$ be an object with an internal index, like $\fR_{\mu\nu}{}^{\alpha}$, and let $X_{\ov{\cA}\ov{\cB}}$ be the antisymmetric matrix that \eqref{IndexRelation} associates to it, in the frame $\mathring\cE$. With $\ov{\cA}=(\ov a,\ov\alpha)$ we write its components as
\begin{equation}
X_{ab}=-X_{\ov a\ov b}\,,\qquad X_{a\alpha}=\sqrt2\,X_{\ov a\ov\alpha}\,,\qquad -X_{\ov\alpha\ov\beta}=-g\,f_{\alpha\beta\gamma}\,X^{\gamma}+X'_{\alpha\beta}\,,
\label{Xblocks}
\end{equation}
where the internal block is written in the same normalization as $X_{ab}=-X_{\ov a\ov b}$, its first term is the adjoint action of $X^{\alpha}$ and $X'_{\alpha\beta}$ is the remainder. For the curvature \eqref{Acomp}, $X^{\alpha}=\fR_{\mu\nu}{}^{\alpha}$, the components are
\begin{equation}
X_{ab}=R^{(-)}_{\mu\nu ab}-\fR_{[\mu|a\alpha|}\,\fR_{\nu]b}{}^{\alpha}\,,\qquad
X_{a\alpha}=2\,D_{[\mu}\fR_{\nu]a\alpha}\,,\qquad
X'_{\alpha\beta}=-\fR_{\mu c[\alpha}\,\fR_{\nu}{}^{c}{}_{\beta]}\,,
\label{Fblocks}
\end{equation}
where $\fR_{\mu a}{}^{\alpha}=\fR_{\mu\nu}{}^{\alpha}\,e^{\nu}{}_{a}$, the antisymmetrization has weight one, and on an object with an internal index $D_{\mu}$ contains in addition the adjoint action of $\fF_{\mu}{}^{\alpha}$,
\begin{equation}
D_{\mu}\fR_{\nu a}{}^{\alpha}=\partial_{\mu}\fR_{\nu a}{}^{\alpha}+\hw_{\mu a}{}^{b}\,\fR_{\nu b}{}^{\alpha}+g\,f^{\alpha}{}_{\beta\gamma}\,\fF_{\mu}{}^{\beta}\,\fR_{\nu a}{}^{\gamma}\,.
\label{Dcov}
\end{equation}
The contraction $\kappa_{\alpha\beta}X^{\alpha}Y^{\beta}$ of two such objects is evaluated in this frame as in \eqref{IndexDecomp1}--\eqref{bdef}: it is the sum of the contractions over the Lorentz, the mixed and the internal components, and the purely adjoint part of the latter is proportional to the contraction itself, so that moving it to the left-hand side produces the factor $\frac b2$. At leading order only the Lorentz components contribute, $\kappa_{\alpha\beta}X^{\alpha}Y^{\beta}=\frac b2X_{ab}Y^{ab}$, which is \eqref{leadingrules}. In the main text this is needed only for the curvature; the general rule is given in appendix \ref{app:twoform}, where it is used for the two-form.

\subsection{The redefinition of the two-form}
\label{sec:Bredef}

The first consequence of the rotation \eqref{Urot} concerns the Chern--Simons terms in \eqref{Hhatexact}, which are not invariant. The Chern--Simons terms of $\fF_{\mu}{}^{\alpha}$ are the ones of the connection of the frame $\mathring\cE$ plus the terms produced by the rotation \eqref{Urot}, a total derivative and the Wess--Zumino term of the rotation. The connection of the frame $\mathring\cE$ contributes the Chern--Simons terms of $\hw_{\mu ab}$, the internal components reproduce the left-hand side as in \eqref{bdef}, and the mixed components give a covariant three-form. The result, derived in appendix \ref{app:twoform}, is
\begin{equation}
\hat H_{\mu\nu\rho}=3\,\partial_{[\mu}b_{\nu\rho]}+\frac{3b}{2}\,\hO_{\mu\nu\rho}-\frac b4\,\Sigma_{\mu\nu\rho}\,,\qquad
\hO_{\mu\nu\rho}=\hw_{[\mu|a}{}^{b}\,\partial_{|\nu}\hw_{\rho]b}{}^{a}+\frac23\,\hw_{[\mu|a}{}^{b}\,\hw_{|\nu|b}{}^{c}\,\hw_{|\rho]c}{}^{a}\,,
\label{HhatB}
\end{equation}
where $\hO_{\mu\nu\rho}$ are the Chern--Simons terms in the normalization of \cite{BLM2}, $\Sigma_{\mu\nu\rho}=6\,\kappa_{\alpha\beta}\,\fR_{[\mu|a|}{}^{\alpha}\,D_{\nu}\fR_{\rho]}{}^{a\beta}$ is a covariant three-form, built with the derivative \eqref{Dcov}, for which $\Sigma_{\mu\nu\rho}=3b\,R^{(-)}_{[\mu|a|}{}^{cd}\,D_{\nu}R^{(-)}_{\rho]}{}^{a}{}_{cd}+O(b^{2})$, and
\begin{equation}
\boxed{\;b_{\mu\nu}=\bar b_{\mu\nu}+e_{\mu}{}^{a}e_{\nu}{}^{b}\,\big(b^{2}\,b^{(2)}_{ab}+b^{3}\,b^{(3)}_{ab}\big)+O(b^{4})\,,\;}
\label{Bredef}
\end{equation}
with $b^{(2)}_{ab}$ given in \eqref{beta2} below and $b^{(3)}_{ab}$ in appendix \ref{app:twoform}; the Wess--Zumino term of the rotation contributes at order $b^{4}$. Since $\hat H_{\mu\nu\rho}$, $\Sigma_{\mu\nu\rho}$ and the curvature are Lorentz tensors and $\hw_{\mu ab}$ is a Lorentz connection, the two-form $b_{\mu\nu}$ transforms only with the Green--Schwarz transformation of the Lorentz group: if $\delta e^{\mu}{}_{a}=e^{\mu}{}_{b}\Lambda^{b}{}_{a}$, then $\delta\hw_{\mu ab}=\partial_{\mu}\Lambda_{ab}+\hw_{\mu a}{}^{c}\Lambda_{cb}-\Lambda_{a}{}^{c}\,\hw_{\mu cb}$ and
\begin{equation}
\delta b_{\mu\nu}=-\frac b2\,\partial_{[\mu}\Lambda^{ab}\,\hw_{\nu]ab}\,,
\label{GSB}
\end{equation}
up to a gauge transformation of the two-form, which is the transformation of \cite{BLM2}. This is the redefinition that removes the quadratic and cubic contributions to the transformation of the two-form. The quadratic term of \eqref{Bredef} is
\begin{equation}
b^{(2)}_{ab}=-\frac14\,\partial_{[a}\omega^{cde}\,R^{(-)}_{b]cde}-\frac18\,\omega^{cde}\,\omega_{[b|c|}{}^{f}\,\partial_{a]}\omega_{fde}+\frac14\,\omega^{cde}\,\omega_{[b|d|}{}^{f}\,\partial_{a]}\omega_{cef}\,,
\label{beta2}
\end{equation}
where $\omega_{abc}$ stands for $e^{\mu}{}_{a}\,\hw_{\mu bc}$, the torsionful spin connection of the covariant fields, $\partial_{a}=e^{\mu}{}_{a}\partial_{\mu}$ acts on the object to its right and the flat indices are raised and lowered with $g_{ab}$. The cubic term $b^{(3)}_{ab}$ is given in appendix \ref{app:twoform}. As for the vielbein, the notation is the one of \cite{BLM2} with the expansion written in the opposite direction and the powers of $b$ factored out. The comparison is direct. Writing the curvature in \eqref{beta2} in terms of the connection, $R^{(-)}_{bcde}=\partial_{b}\omega_{cde}-\partial_{c}\omega_{bde}+\dots$, the term with $\partial_{b}\omega_{cde}$ drops by antisymmetry, and \eqref{beta2} becomes the antisymmetric part of
\begin{equation}
\frac14\,\partial_{a}\omega^{cde}\,\partial_{c}\omega_{bde}-\frac14\,\partial_{a}\omega^{cde}\,\omega^{f}{}_{de}\,\omega^{(+)}_{bcf}+\frac18\,\partial_{a}\omega^{cde}\,\omega_{bc}{}^{f}\,\omega_{fde}+\frac14\,\partial_{a}\omega^{cde}\,\omega_{cb}{}^{f}\,\omega_{fde}+\frac14\,\partial_{a}\omega^{cde}\,\omega_{bd}{}^{f}\,\omega_{cef}\,,
\label{b2BM}
\end{equation}
with $\omega^{(+)}_{abc}=\omega_{abc}-\hat H_{abc}$. This is minus the term of order $b^{2}$ of the redefinition given in \cite{BLM2}, where the two-form of the double frame is written in terms of the supergravity one: the two redefinitions coincide at this order, and not only up to covariant terms and gauge transformations. In \eqref{beta2} the connection and the curvature are those of $e^{\mu}{}_{a}$ and $\hat H_{\mu\nu\rho}$, which depend on $b$; this fixes the terms of order $b^{3}$ in $b^{(3)}_{ab}$. The redefinition is determined up to covariant terms and up to gauge transformations of the two-form. In particular, the Chern--Simons terms of the torsionful connection can be traded for the ones of the spin connection,
\begin{equation}
\hat H_{\mu\nu\rho}=3\,\partial_{[\mu}b'_{\nu\rho]}+\frac{3b}{2}\,\Omega_{\mu\nu\rho}+\frac b4\,K_{\mu\nu\rho}-\frac b4\,\Sigma_{\mu\nu\rho}\,,\qquad
b'_{\mu\nu}=b_{\mu\nu}+\frac b4\,\omega_{[\mu}{}^{ab}\,\hat H_{\nu]ab}\,,
\label{Bprime}
\end{equation}
with $\Omega_{\mu\nu\rho}$ the Chern--Simons terms built as in \eqref{HhatB} from the spin connection $\omega_{\mu ab}$, without torsion, and
\begin{equation}
K_{abc}=-3\,\hat H_{[a}{}^{de}\,R_{bc]de}-\frac32\,\hat H_{[a}{}^{de}\,\nabla_{b}\hat H_{c]de}+\frac12\,\hat H_{ade}\,\hat H_{b}{}^{e}{}_{f}\,\hat H_{c}{}^{fd}\,,
\label{Kdef}
\end{equation}
so that $b'_{\mu\nu}$ transforms with the Green--Schwarz transformation of the spin connection; the first-order term of \eqref{Bprime} is the known redefinition of the two-form at first order \cite{MN}.

\subsection{The covariant form of the action}
\label{sec:twoform}

In terms of the covariant vielbein, of the three-form \eqref{Hhatexact} and of the curvature \eqref{Acomp}, the action \eqref{ExtendAction} is, exactly in $b$,
\begin{equation}
S=\int d^{D}x\sqrt{-g}\,e^{-2\phi}\Big[R+4(\partial\phi)^{2}-\frac1{12}\hat H_{\mu\nu\rho}\hat H^{\mu\nu\rho}-\frac14\,\kappa_{\alpha\beta}\,\fR_{\mu\nu}{}^{\alpha}\fR^{\mu\nu\beta}\Big]\,,
\label{Scov}
\end{equation}
with $e^{-2d}=\sqrt{-g}\,e^{-2\phi}$. All the higher-derivative terms are in the last one and in $\hat H_{\mu\nu\rho}$. For the curvature, with the components \eqref{Fblocks}, the contraction is
\begin{align}
\kappa_{\alpha\beta}\,\fR_{\mu\nu}{}^{\alpha}\fR^{\mu\nu\beta}=\frac b2\,\Big[&\big(R^{(-)}_{\mu\nu ab}-\fR_{[\mu|a\alpha|}\,\fR_{\nu]b}{}^{\alpha}\big)\big(R^{(-)\mu\nu ab}-\fR^{[\mu|a|}{}_{\beta}\,\fR^{\nu]b\beta}\big)+4\,D_{[\mu}\fR_{\nu]a\alpha}\,D^{\mu}\fR^{\nu a\alpha}\nonumber\\
&+2\,g\,f_{\alpha\beta\gamma}\,\fR^{\nu c\alpha}\,\fR_{\mu\nu}{}^{\beta}\,\fR^{\mu}{}_{c}{}^{\gamma}
+\tfrac12\,\kappa_{\alpha\beta}\,\kappa_{\gamma\delta}\,\fR_{\mu\rho}{}^{\alpha}\fR_{\nu}{}^{\rho\beta}\,\fR^{\mu\sigma\gamma}\fR^{\nu}{}_{\sigma}{}^{\delta}\nonumber\\
&-\tfrac12\,\kappa_{\alpha\beta}\,\kappa_{\gamma\delta}\,\fR_{\mu\nu}{}^{\alpha}\fR_{\rho\sigma}{}^{\beta}\,\fR^{\mu\sigma\gamma}\fR^{\rho\nu\delta}\Big]\,,
\label{FFmaster}
\end{align}
exactly in $b$. The first two terms are the contractions over the Lorentz and the mixed components \eqref{Fblocks}, the third one is linear in $X'_{\alpha\beta}$ and the last two are quadratic in it. At leading order $\kappa_{\alpha\beta}\fR_{\mu\nu}{}^{\alpha}\fR_{\rho\sigma}{}^{\beta}=\frac b2R^{(-)}_{\mu\nu ab}R^{(-)}_{\rho\sigma}{}^{ab}$, and the first term of \eqref{FFmaster} gives the four-derivative Lagrangian $-\frac b8R^{(-)}_{\mu\nu ab}R^{(-)\mu\nu ab}$ of \cite{BdR}, built from the curvature \eqref{Rtors} of the torsionful connection. The next order follows by evaluating the contractions in \eqref{FFmaster} at leading order,
\begin{align}
-\frac14\,\kappa_{\alpha\beta}\,\fR_{\mu\nu}{}^{\alpha}\fR^{\mu\nu\beta}={}&-\frac b8\,R^{(-)}_{\mu\nu ab}R^{(-)\mu\nu ab}\nonumber\\
&+\frac{b^{2}}{8}\Big[-R^{(-)}_{\mu\nu ab}R^{(-)\mu b}{}_{cd}R^{(-)\nu a cd}-2\,D_{[\mu}R^{(-)}_{\nu]acd}D^{\mu}R^{(-)\nu acd}\nonumber\\
&\qquad\ \ +2\,R^{(-)\nu c}{}_{de}R^{(-)}_{\mu\nu}{}^{e}{}_{f}R^{(-)\mu}{}_{c}{}^{fd}\Big]+O(b^{3})\,,
\label{FF2}
\end{align}
with $R^{(-)}_{\mu a cd}=R^{(-)}_{\mu\nu cd}\,e^{\nu}{}_{a}$ and $D_{\mu}R^{(-)}_{\nu acd}=\partial_{\mu}R^{(-)}_{\nu acd}+\hw_{\mu a}{}^{e}R^{(-)}_{\nu ecd}+\hw_{\mu c}{}^{e}R^{(-)}_{\nu aed}+\hw_{\mu d}{}^{e}R^{(-)}_{\nu ace}$. This is the off-shell Lagrangian in terms of covariant fields. Its form up to field redefinitions is obtained by integrating by parts the second term of \eqref{FFmaster}, with the Bianchi identity of the curvature and the commutator of two covariant derivatives. These manipulations hold to all orders, since the contraction with $\kappa_{\alpha\beta}$ is invariant, and the result is
\begin{align}
-\frac14\,\kappa_{\alpha\beta}\,\fR_{\mu\nu}{}^{\alpha}\fR^{\mu\nu\beta}={}&-\frac b8\,R^{(-)}_{\mu\nu ab}R^{(-)\mu\nu ab}-\frac b{24}\,\hat H^{\mu\nu\rho}\,\Sigma_{\mu\nu\rho}\nonumber\\
&+\frac b{16}\kappa_{\alpha\beta}\kappa_{\gamma\delta}\Big[3\fR_{[\mu\nu}{}^{\alpha}\fR_{\rho\sigma]}{}^{\beta}\fR^{\mu\nu\gamma}\fR^{\rho\sigma\delta}+\fR_{\mu\rho}{}^{\alpha}\fR_{\nu}{}^{\rho\beta}\fR^{\mu\sigma\gamma}\fR^{\nu}{}_{\sigma}{}^{\delta}\Big]\nonumber\\
&-\frac b4\,\kappa_{\alpha\beta}\,\mathsf E_{\nu}{}^{\alpha}\mathsf E^{\nu\beta}\nonumber\\
&+\frac b4\,\Big(R^{(-)}_{\mu\nu}+2\,\nabla_{\mu}\partial_{\nu}\phi-\frac12\,\kappa_{\alpha\beta}\,\fR_{\mu\rho}{}^{\alpha}\fR_{\nu}{}^{\rho\beta}\Big)\,\kappa_{\gamma\delta}\,\fR^{\mu\sigma\gamma}\fR^{\nu}{}_{\sigma}{}^{\delta}+O(b^{4})\,,
\label{FFreorg}
\end{align}
up to total derivatives in \eqref{Scov}, where
\begin{align}
\mathsf E_{\nu}{}^{\alpha}&=\nabla^{\mu}\fR_{\mu\nu}{}^{\alpha}+g\,f^{\alpha}{}_{\beta\gamma}\,\fF^{\mu\beta}\,\fR_{\mu\nu}{}^{\gamma}-2\,\partial^{\mu}\phi\,\fR_{\mu\nu}{}^{\alpha}+\frac12\,\hat H_{\nu}{}^{\rho\sigma}\fR_{\rho\sigma}{}^{\alpha}\,,\qquad R^{(-)}_{ab}=R^{(-)c}{}_{acb}\,,
\label{Edef}
\end{align}
and $\Sigma_{\mu\nu\rho}$ is the three-form defined below \eqref{HhatB}. Here $\mathsf E_{\nu}{}^{\alpha}$ is the variation of \eqref{Scov} with respect to $\fF_{\nu}{}^{\alpha}$ at fixed vielbein, two-form and dilaton, and $R^{(-)}_{ab}$ is the Ricci tensor of the torsionful connection, $R^{(-)}_{ab}=R_{ab}-\frac14\hat H_{acd}\hat H_{b}{}^{cd}-\frac12\nabla^{c}\hat H_{cab}$ with $R_{ab}$ the Ricci tensor of $g_{\mu\nu}$. The symmetric and antisymmetric parts of $R^{(-)}_{\mu\nu}+2\nabla_{\mu}\partial_{\nu}\phi$ are the two-derivative field equations of the metric, at fixed $d$, and of the two-form, up to the term $\partial^{\rho}\phi\,\hat H_{\rho\mu\nu}$ of the latter, which does not contribute in \eqref{FFreorg}, and the symmetric part of the bracket in the last line of \eqref{FFreorg} is the variation of \eqref{Scov} with respect to the metric at fixed $\fF_{\mu}{}^{\alpha}$. The terms of \eqref{FFreorg} have different roles.

The second term of the first line combines with the three-form. In section \ref{sec:Bredef} we showed that $\hat H_{\mu\nu\rho}$ differs from a three-form with the Chern--Simons terms of $\hw_{\mu ab}$ by $-\frac b4\Sigma_{\mu\nu\rho}$, see \eqref{HhatB}, so that $-\frac1{12}\hat H_{\mu\nu\rho}\hat H^{\mu\nu\rho}-\frac b{24}\hat H^{\mu\nu\rho}\Sigma_{\mu\nu\rho}=-\frac1{12}\mathring H_{\mu\nu\rho}\mathring H^{\mu\nu\rho}+O(b^{4})$ with $\mathring H_{\mu\nu\rho}=\hat H_{\mu\nu\rho}+\frac b4\Sigma_{\mu\nu\rho}$.

The last two lines vanish with the field equations. At leading order and for $\phi=0$ the Lorentz and the mixed components \eqref{Xblocks} of $X^{\alpha}=\mathsf E_{\nu}{}^{\alpha}$ are
\begin{align}
X_{ab}&=\nabla^{\mu}R^{(-)}_{\mu\nu ab}+\tfrac12\,\hat H_{\nu}{}^{\rho\sigma}R^{(-)}_{\rho\sigma ab}
=2\,\nabla^{\scriptscriptstyle(-)}_{[a}R^{(-)}_{|\nu|b]}-\hat H_{ab}{}^{c}\,R^{(-)}_{\nu c}+2\,\hat H_{\nu[a}{}^{c}\,R^{(-)}_{|c|b]}\,,\nonumber\\
X_{a\alpha}&=-\nabla^{\scriptscriptstyle(-)}_{a}\mathsf E_{\nu\alpha}-\hat H_{\nu a}{}^{c}\,\mathsf E_{c\alpha}-R^{(-)}_{ca}\,\fR^{c}{}_{\nu\alpha}\,,
\label{lemma}
\end{align}
where in the first line $\nabla$ acts on the curved indices with the Levi-Civita connection and on the flat ones with $\hw_{\mu a}{}^{b}$, $\nabla^{\scriptscriptstyle(-)}_{a}$ is the covariant derivative with $\hw_{\mu a}{}^{b}$ on all the indices, written as flat ones, and in the second line the internal index $\alpha$ is, at this order, a pair of Lorentz indices. The first line is the statement that the torsionful connection solves its own field equation when the supergravity fields solve theirs \cite{BdR}; it holds when $\partial_{[\mu}\hat H_{\nu\rho\sigma]}=0$, and the corrections are of order $b$. In the presence of the dilaton the right-hand sides are again proportional to the two-derivative field equations \cite{BdR}. Therefore $\kappa_{\alpha\beta}\mathsf E_{\nu}{}^{\alpha}\mathsf E^{\nu\beta}$ is quadratic in the two-derivative field equations up to terms of order $b^{4}$, and the last term of \eqref{FFreorg} is proportional to the field equation of the metric of the remaining terms, up to terms of the same kind. Both can be removed, through order $b^{3}$, by covariant field redefinitions of order $b^{2}$ of the metric and of the two-form.

The remaining terms are the action up to field redefinitions. At leading order the two contractions in the second line of \eqref{FFreorg} are $\kappa_{\alpha\beta}\fR_{[\mu\nu}{}^{\alpha}\fR_{\rho\sigma]}{}^{\beta}=\frac b2\,T_{\mu\nu\rho\sigma}$ and $\kappa_{\alpha\beta}\fR_{\mu\rho}{}^{\alpha}\fR_{\nu}{}^{\rho\beta}=\frac b2\,T_{\mu\nu}$, and therefore
\begin{equation}
\boxed{\;\begin{aligned}{\cal L}=\sqrt{-g}\,e^{-2\phi}\Big[&R+4(\partial\phi)^{2}-\frac1{12}\,\mathring H_{\mu\nu\rho}\mathring H^{\mu\nu\rho}\\&-\frac b8\,R^{(-)}_{\mu\nu ab}R^{(-)\mu\nu ab}+\frac{b^{3}}{64}\big(3\,T_{\mu\nu\rho\sigma}T^{\mu\nu\rho\sigma}+T_{\mu\nu}T^{\mu\nu}\big)+O(b^{4})\Big]\,,\end{aligned}\;}
\label{LBdR}
\end{equation}
with
\begin{equation}
\begin{aligned}
T_{\mu\nu\rho\sigma}&=R^{(-)}_{[\mu\nu}{}^{ab}R^{(-)}_{\rho\sigma]ab}\,,\qquad T_{\mu\nu}=R^{(-)}_{\mu\lambda}{}^{ab}R^{(-)}_{\nu}{}^{\lambda}{}_{ab}\,,\\
\mathring H_{\mu\nu\rho}&=H_{\mu\nu\rho}+\frac b4\,\Big(-3\,\hat H_{[\mu}{}^{ab}R_{\nu\rho]ab}-\frac32\,\hat H_{[\mu}{}^{ab}\,\nabla_{\nu}\hat H_{\rho]ab}+\frac12\,\hat H_{\mu ab}\,\hat H_{\nu}{}^{b}{}_{c}\,\hat H_{\rho}{}^{ca}\Big)\,,\\
\hat H_{\mu ab}&=e^{\nu}{}_{a}\,e^{\rho}{}_{b}\,\Big(H_{\mu\nu\rho}+\frac b4\,K_{(1)\mu\nu\rho}+\frac{b^{2}}{16}\,K_{(2)\mu\nu\rho}-\frac{3b^{2}}{4}\,R^{(-)}_{[\mu|c|}{}^{de}\,D_{\nu}R^{(-)}_{\rho]}{}^{c}{}_{de}\Big)+O(b^{3})\,,\\
K_{(1)\mu\nu\rho}&=-3\,H_{[\mu}{}^{ab}R_{\nu\rho]ab}-\frac32\,H_{[\mu}{}^{ab}\,\nabla_{\nu}H_{\rho]ab}+\frac12\,H_{\mu ab}\,H_{\nu}{}^{b}{}_{c}\,H_{\rho}{}^{ca}\,,\\
K_{(2)\mu\nu\rho}&=-3\,K_{(1)[\mu}{}^{ab}R_{\nu\rho]ab}-\frac32\,K_{(1)[\mu}{}^{ab}\,\nabla_{\nu}H_{\rho]ab}-\frac32\,H_{[\mu}{}^{ab}\,\nabla_{\nu}K_{(1)\rho]ab}+\frac32\,K_{(1)[\mu|ab|}\,H_{\nu}{}^{b}{}_{c}\,H_{\rho]}{}^{ca}\,.
\end{aligned}
\label{Ttensors}
\end{equation}
The tensors in the first line are built from the curvature \eqref{Rtors} of the torsionful connection, and $\mathring H_{\mu\nu\rho}=3\,\partial_{[\mu}b_{\nu\rho]}+\frac{3b}{2}\,\hO_{\mu\nu\rho}$ in terms of the two-form $b_{\mu\nu}$ and of the Chern--Simons terms $\hO_{\mu\nu\rho}$ of section \ref{sec:Bredef}. In the second line $H_{\mu\nu\rho}=3\,\partial_{[\mu}b'_{\nu\rho]}+\frac{3b}{2}\,\Omega_{\mu\nu\rho}$ is the three-form with the Chern--Simons terms of the spin connection, $R_{\mu\nu ab}$ is the Riemann tensor and $\nabla_{\mu}$ acts with the Levi-Civita connection on the curved indices and with the spin connection on the flat ones. The second line is exact: it follows from \eqref{HhatB} and \eqref{Bprime}, and the expression in parentheses is the tensor \eqref{Kdef}. The three-form $\hat H_{\mu\nu\rho}$ in it, which is also the torsion of the connection in $R^{(-)}_{\mu\nu ab}$, is given in the third line in terms of $H_{\mu\nu\rho}$ through order $b^{2}$, which is what the action requires through order $b^{3}$. It follows from the exact relation $\hat H_{\mu\nu\rho}=\mathring H_{\mu\nu\rho}-\frac b4\Sigma_{\mu\nu\rho}$ of \eqref{HhatB} by iteration, with $\Sigma_{\mu\nu\rho}$ at leading order: in the last term of the third line the curvature and the covariant derivative are those of the torsionful connection with $H_{\mu\nu\rho}$ as the torsion. The indices of $H_{\mu\nu\rho}$, $K_{(1)\mu\nu\rho}$ and $K_{(2)\mu\nu\rho}$ are converted into flat ones with the vielbein \eqref{vielredef}, as in the third line. At first order, $\mathring H_{\mu\nu\rho}=H_{\mu\nu\rho}+\frac b4K_{(1)\mu\nu\rho}+O(b^{2})$. This is the dependence on the three-form through cubic order: there is no independent coupling at order $b^{2}$, in agreement with \cite{BdR}, and at order $b^{3}$ the only couplings are the two quartic terms of \eqref{LBdR}. The coefficients $3$ and $1$ are the ones of the two quartic terms in the second line of \eqref{FFreorg}. The first of them is proportional to the square of $\partial_{[\mu}\hat H_{\nu\rho\sigma]}$, since the Bianchi identity of \eqref{Hhatexact} is $4\,\partial_{[\mu}\hat H_{\nu\rho\sigma]}=-3\,\kappa_{\alpha\beta}\,\fR_{[\mu\nu}{}^{\alpha}\fR_{\rho\sigma]}{}^{\beta}$. The torsion of the connection in \eqref{LBdR} is $\hat H_{\mu\nu\rho}=\mathring H_{\mu\nu\rho}-\frac b4\Sigma_{\mu\nu\rho}$. Replacing it by $\mathring H_{\mu\nu\rho}$, as in \cite{BdR}, changes the Lagrangian at order $b^{3}$ by a term proportional to the Lorentz components of $\mathsf E_{\nu}{}^{\alpha}$, because the variation of the first two terms with respect to the connection is its field equation, and shifts the two-form by a term of order $b^{3}$; this term can also be removed.

\paragraph*{The gravitational sector.}\label{sec:gravity} The purely gravitational couplings through cubic order follow from \eqref{LBdR}. The two-form cannot be set to zero in a covariant way, since it enters only through the field strength $\hat H_{\mu\nu\rho}$ that contains the Lorentz Chern--Simons terms, with Bianchi identity $\partial_{[\mu}\hat H_{\nu\rho\sigma]}\propto R^{(-)}_{[\mu\nu}{}^{ab}R^{(-)}_{\rho\sigma]ab}$. Its dependence is collected in the curvature of the torsionful connection, as in \cite{BdR}. When the torsion is dropped in the curvature, together with the kinetic term of the three-form, and for a vanishing dilaton, $e^{-2d}=\sqrt{-g}$, the result is
\begin{equation}
{\cal L}=\sqrt{-g}\,\Big[R-\frac{b}{8}\,R_{\mu\nu\rho\sigma}R^{\mu\nu\rho\sigma}+\frac{b^{3}}{64}\,\big(3\,T_{\mu\nu\rho\sigma}T^{\mu\nu\rho\sigma}+T_{\mu\nu}T^{\mu\nu}\big)+O(b^{4})\Big]\,,
\label{Lgrav}
\end{equation}
with the tensors \eqref{Ttensors} built from the Riemann tensor $R_{\mu\nu ab}$ of $g_{\mu\nu}$ instead of $R^{(-)}_{\mu\nu ab}$. This is the pure gravitational Lagrangian up to covariant field redefinitions, which remove all the terms proportional to $R_{\mu\nu}$ and $R$. There is no independent coupling at order $b^{2}$, and the quartic couplings at order $b^{3}$ agree with the combination of \cite{BdR} (see also \cite{PAG}).

\section{Two tests: the cosmological ansatz and the fivebrane throat}
\label{sec:tests}

We test the results of the previous sections on two one-dimensional backgrounds. The first one is the cosmological ansatz, for which the coefficients of the $\alpha'$ expansion are known. The second one is $\mathbb{R}_{t}\times S^{3}\times T^{6}$ with $H$-flux, on which the two-form sector is active and whose static solutions are the linear-dilaton throats of the heterotic fivebrane.

\subsection{The cosmological ansatz}
\label{sec:cosmo}

The simplest backgrounds on which the cubic action can be tested against string theory are the cosmological ones, in which the fields depend only on time. Classical string theory on backgrounds that do not depend on $d$ spatial coordinates has a continuous $O(d,d)$ symmetry to all orders in $\ap$ \cite{Sen}, which at the two-derivative level is the symmetry of the cosmological equations found in \cite{MV}. Beyond two derivatives the symmetry is not manifest in terms of the metric, the two-form and the dilaton, and it is realized only after field redefinitions that are not covariant from the $D$-dimensional point of view. The classification of \cite{HZ1,HZ2} exploits this fact. For purely time-dependent backgrounds the duality-invariant corrections can be brought, order by order and with field redefinitions, to a form that contains only first derivatives in time: the dilaton appears only in the two-derivative term, and the remaining fields enter through traces of even powers of the time derivative of the $O(d,d)$ generalized metric of the spatial slice. The trace of the second power can also be removed beyond the lowest order. The $\ap$ expansion of a string theory on this class of backgrounds is then encoded in a set of coefficients: a single one at orders $\ap$ and $\ap^{2}$, two at order $\ap^{3}$ and, in general, one for each partition of the number of pairs of derivatives into integers larger than one. The classification does not determine these coefficients, which distinguish the different string theories, but it allows one to study the cosmological equations to all orders in $\ap$, and it was used in \cite{HZ1,HZ2} to exhibit duality-invariant theories with non-perturbative de Sitter solutions in the string frame.

The coefficients were computed in \cite{CHM1,CHM2} through order $\ap^{3}$ for the bosonic, heterotic and type II strings, by reducing the known $D$-dimensional actions and bringing the result to the canonical form with a systematic procedure of field redefinitions. Since the couplings of the two-form are fixed by the $O(d,d)$ symmetry, it is sufficient to reduce with a vanishing two-form. In particular, the quartic Riemann terms with coefficient $\zeta(3)$ were shown to be compatible with the symmetry \cite{CHM1}. For the type II strings the only non-vanishing coefficients through this order are the two of order $\ap^{3}$, which are proportional to $\zeta(3)$; the heterotic string has the same transcendental terms and, in addition, rational contributions at orders $\ap$ and $\ap^{3}$ \cite{CHM2}. These coefficients are a simple test for any construction of the $\ap$ corrections, and the rational ones are those that the identification should reproduce. The same class of backgrounds was considered in the presence of matter in \cite{LMG}, where the identification was applied to double field theory coupled to a generalized scalar field and, through the correspondence between scalar fields and perfect fluids, to a perfect fluid. The higher-derivative corrections induced in the matter sector were shown to be removable, to any order, with field redefinitions at the supergravity level, so that the $\ap$ corrections generated by the identification are contained in the vacuum Lagrangian, which is the one that we test here.

We consider the cosmological ansatz with flat spatial slices,
\begin{equation}
ds^{2}=-n(t)^{2}dt^{2}+\sum_{i=1}^{D-1}a_{i}(t)^{2}dx_{i}^{2}\,,\qquad b_{\mu\nu}=0\,,\qquad \phi=\phi(t)\,.
\label{ansatz}
\end{equation}
In the notation of \cite{HZ1,CHM2}, the canonical form of the reduced action is
\begin{equation}
I=\int dt\,n\,e^{-\Phi}\Big[-(\cD\Phi)^{2}+\sum_{k\geq1}\ap^{\,k-1}c_{k}\,\tr(\cD\cS)^{2k}+\text{multi-trace terms}\Big]\,,\qquad c_{1}=-\tfrac18\,,
\label{HZ}
\end{equation}
with $\cS$ the $O(D-1,D-1)$ generalized metric of the spatial slice, $\cD=n^{-1}\partial_{t}$, not to be confused with the flat derivative $\cD_{\cA}$ of the extended space, and $e^{-\Phi}=\sqrt{\det g}\,e^{-2\phi}$; the first multi-trace structure appears at order $\ap^{3}$,
\begin{equation}
\ap^{3}\big[c_{4,0}\tr(\cD\cS)^{8}+c_{4,1}\big(\tr(\cD\cS)^{4}\big)^{2}\big]\,.
\label{HZ3}
\end{equation}
The heterotic coefficients are \cite{CHM2} $c_{2}=\frac{1}{2^{7}}$, $c_{3}=0$, $c_{4,0}=-\frac{3\zeta(3)}{2^{12}}$ and $c_{4,1}=-\frac{15}{2^{19}}+\frac{\zeta(3)}{2^{12}}$, where the transcendental contributions come from the quartic Riemann term and the rational ones from the terms fixed by supersymmetry \cite{BdR}.

On the ansatz \eqref{ansatz} the flat derivatives along the spatial directions vanish, the only non-vanishing fluxes are
\begin{equation}
F_{\un0\,\ov i\,\un j}=F_{\ov0\,\ov i\,\un j}=\frac{1}{\sqrt2}\,\delta^{k}_{\ov i}\,\delta^{l}_{\un j}\,H_{kl}\,,\qquad F_{\un0}=F_{\ov0}=\frac{1}{\sqrt2}\,\cD\Phi\,,\qquad H_{kl}={\rm diag}\big(H_{1},\dots,H_{D-1}\big)\,,
\label{cosmofluxes}
\end{equation}
where $H_{i}=\cD\ln a_{i}$, the indices $k,l$ label the spatial directions of the ansatz and $\delta^{k}_{\ov i}$, $\delta^{l}_{\un j}$ identify them with the flat spatial indices of the two sectors. The evaluation of \eqref{S3} is a polynomial computation. On this ansatz the two-form sector is absent. The identified gauge field points along the boost generators $M_{0i}$, for which no Chern--Simons term is generated, and the residual double Lorentz symmetry is not deformed (section \ref{sec:nocosmo}). The expansion of the action is nevertheless non-trivial at every order computed: $\cR^{(2,0)}$ and $\cR^{(3,0)}$ do not vanish on \eqref{ansatz}, and their contributions cannot be removed by field redefinitions (section \ref{sec:triangle}). The comparison with \cite{CHM2} is therefore a test of the complete cubic action.

Reducing $\cR^{(0,0)}$, $\cR^{(1,0)}$, $\cR^{(2,0)}$ and $\cR^{(3,0)}$ on \eqref{ansatz} with four independent scale factors, which suffices to separate the structures of \eqref{HZ3}, and performing the field redefinitions of the lapse, the dilaton and the scale factors that remove higher time derivatives and the terms with $\tr(\cD\cS)^{2}$, we find, in the normalization of \eqref{HZ} and with $b=-\ap$,
\begin{equation}
c_{2}=\frac{1}{2^{7}}\,,\qquad c_{3}=0\,,\qquad c_{4,0}=0\,,\qquad c_{4,1}=-\frac{15}{2^{19}}\,.
\label{cosmoresult}
\end{equation}
These are the heterotic coefficients of \cite{CHM2} with the $\zeta(3)$ terms removed, which is the expected result: the quartic Riemann term with transcendental coefficient is not generated by the identification, which gives a rational result at every order, while the entire rational part of the heterotic action through order $\ap^{3}$ is reproduced. The vanishing of $c_{3}$ and of $c_{4,0}$ and the value of $c_{4,1}$, which receives contributions from $\cR^{(2,0)}$, from $\cR^{(3,0)}$ and from the iteration of the field redefinitions needed at the lower orders \cite{CHM2}, are each a check of the cubic action. The relation $b=-\ap$, required by the sign of $c_{2}$ in the canonical form \eqref{Lcanon}, fixes the sign convention relating the parameter \eqref{bdef} of the identification to the string tension, and it is used in section \ref{sec:s3}. The intermediate steps that lead to \eqref{cosmoresult}, including the reduced Lagrangians and the field redefinitions, are given in appendix \ref{sec:cosmosteps}.

\subsection{$\mathbb{R}_{t}\times S^{3}\times T^{6}$ with $H$-flux: ansatz, reduced action and symmetries}
\label{sec:s3}
\label{sec:s3frame}\label{sec:s3action}

The cosmological ansatz tests a few numbers per order and is insensitive to the two-form sector. A richer class of one-dimensional backgrounds is provided by the Scherk--Schwarz reductions \cite{SS}, in which the dependence on some of the coordinates is carried by a twist, a frame whose brackets close with constant coefficients, and the reduced theory depends on the twist only through these constants. In double field theory the twist is a coordinate-dependent element of the duality group, the constants are generalized fluxes that combine the structure constants of the frame with the flux of the three-form, and the reduction gives the gauged theories \cite{ABMN,GMNP}. The three-sphere with $H$-flux is the basic example: it is a group manifold, its left-invariant frame provides the twist, and the reduction is consistent \cite{LSW}. On such a background the fluxes of the double space depend only on time, as on the cosmological ansatz, and the action is again a polynomial in a few functions of time. The difference is that the structure constants are non-abelian, so that the two-form sector is active and the double Lorentz symmetry is deformed at every order.

String theory provides independent information on this background. The static solutions with a round sphere and a dilaton that is linear in a spatial coordinate are the throats of the fivebrane solutions \cite{Strominger,CHS}, the region close to $k$ coincident fivebranes, where $k$ is the flux of the three-form through the sphere. In this region the worldsheet theory is known exactly: it is the $SU(2)$ WZW model at level $k$ times a linear dilaton \cite{CHS}, and the gradient of the dilaton is fixed by the central charge of the WZW model, $c=3k/(k+2)$ \cite{WZWexact}. Since $k$ is proportional to $h/\ap$, the expansion in $1/k$ is an expansion in $\ap$: the gradient of the dilaton on the throat is known to all orders, and its terms through order $\ap^{3}$ are a target for the cubic action, in the same way as the coefficients of section \ref{sec:cosmo} are on the cosmological ansatz. In addition, the heterotic string admits the symmetric fivebrane, in which the gauge field is turned on along the sphere, and whose throat was argued to be an exact solution \cite{CHS}.

In this section we evaluate the transformation, the brackets and the action of section \ref{sec:cubic} on a background in which the fields depend on time only, three of the nine spatial directions form a squashed three-sphere with $H$-flux and the other six a torus. We give the ansatz and the reduced action, the explicit form of the deformed symmetry and of the brackets, and, in section \ref{sec:s3throat}, the static solutions and their comparison with the worldsheet results.

Let $\sigma^{i}{}_{\mu}$, $i=1,2,3$, be the left-invariant frame of $SU(2)$, with $\mu$ along the coordinates of the sphere, and $k_{i}{}^{\mu}$ its inverse, $2\,\partial_{[\mu}\sigma^{i}{}_{\nu]}=-\epsilon^{i}{}_{jk}\,\sigma^{j}{}_{\mu}\sigma^{k}{}_{\nu}$, with the indices $i,j,k$ raised and lowered with $\delta_{ij}$, so that $\delta_{ij}\,\sigma^{i}{}_{\mu}\sigma^{j}{}_{\nu}$ is the round metric of radius $2$. The ansatz is
\begin{equation}
ds^{2}=-n^{2}dt^{2}+\sum_{i=1}^{3}a_{i}^{2}\,\sigma^{i}{}_{\mu}\sigma^{i}{}_{\nu}\,dx^{\mu}dx^{\nu}+\sum_{m=4}^{9}a_{m}^{2}dy_{m}^{2}\,,\qquad
\bar H_{\mu\nu\rho}=-h\,\epsilon_{ijk}\,\sigma^{i}{}_{\mu}\sigma^{j}{}_{\nu}\sigma^{k}{}_{\rho}\,,\qquad \phi=\phi(t)\,,
\label{s3ansatz}
\end{equation}
with $n$, $a_{i}$, $a_{m}$, $\phi$ functions of $t$ and $h$ a constant, the most general $SU(2)_{L}$-invariant closed three-form. The three-form is the one of the double frame, $\bar H_{\mu\nu\rho}=3\,\partial_{[\mu}\bar b_{\nu\rho]}$, and the sign of $h$ is chosen so that, with the conventions \eqref{omegapm}, the connection $\omega^{(-)}_{abc}=\omega_{abc}+\frac12\bar H_{abc}$ that enters the identification is proportional to $h+a^{2}$ on the round sphere, see \eqref{pqr}. As in section \ref{sec:cosmo}, $e^{-\Phi}=e^{-2\phi}\prod_{i}a_{i}\prod_{m}a_{m}$. This configuration is the most general one invariant under $SU(2)_{L}$, the translations of $T^{6}$ and the reflections of two of the $\sigma^{i}{}_{\mu}$. This means that the reduction is a consistent truncation, whose only residual gauge symmetry is the reparametrization of $t$. The double Lorentz symmetry is fixed by the triangular form of the frame.

The generalized frame factorizes into a time-dependent $O(10,10)$ matrix and a twist carrying the coordinate dependence,
\begin{equation}
E^{M}{}_{A}(t,x)=E^{I}{}_{A}(t)\,\hat E_{I}{}^{M}(x)\,,\qquad
\hat E_{i}{}^{M}=\big(k_{i}{}^{\mu}\,,\,-k_{i}{}^{\nu}\bar b_{\nu\mu}\big)\,,\qquad \hat E^{iM}=\big(0\,,\,\sigma^{i}{}_{\mu}\big)\,,
\label{twist}
\end{equation}
completed by the identity on the time and torus directions, with $\bar b_{\mu\nu}$ a local potential for $\bar H_{\mu\nu\rho}$ and the doubled index split as $V^{M}=(V^{\mu},V_{\mu})$. The twist is a generalized parallelization of $S^{3}$ \cite{LSW} and the reduction is a generalized Scherk--Schwarz reduction \cite{ABMN,GMNP} with time-dependent scalars: its C-brackets close with constant coefficients,
\begin{equation}
[\hat E_{i},\hat E_{j}]=\epsilon_{ij}{}^{k}\hat E_{k}+h\,\epsilon_{ijk}\hat E^{k}\,,\qquad
[\hat E_{i},\hat E^{j}]=-\epsilon_{i}{}^{j}{}_{k}\hat E^{k}\,,\qquad [\hat E^{i},\hat E^{j}]=0\,,
\label{bracket}
\end{equation}
i.e.\ $f_{IJK}$ has the geometric flux $f_{ij}{}^{k}=\epsilon_{ij}{}^{k}$ and the $H$-flux $f_{ijk}=h\epsilon_{ijk}$ as its only components. The time-dependent matrix is the cosmological frame, $E^{I}{}_{\un a}=\frac{1}{\sqrt2}(e_{a}{}^{\mu},-e_{a\mu})$, $E^{I}{}_{\ov a}=\frac{1}{\sqrt2}(e_{a}{}^{\mu},+e_{a\mu})$, with $e^{0}{}_{t}=n$, $e^{i}{}_{\mu}=a_{i}\,\sigma^{i}{}_{\mu}$ on the sphere and $a_{m}$ on the torus. Since the twist is $\eta$-orthogonal and $t$-independent, the fluxes split into the cosmological ones and an algebraic part,
\begin{equation}
F_{ABC}=f_{IJK}E^{I}{}_{A}E^{J}{}_{B}E^{K}{}_{C}+3\,E^{t}{}_{[A}\,\partial_{t}E^{J}{}_{B}\,E_{|J|C]}\,,\qquad F_{A}=F_{A}\big|_{\rm cosm.}\,,
\label{SSflux}
\end{equation}
the derivative part being \eqref{cosmofluxes} and the algebraic part
\begin{equation}
F_{(s_{1}i)(s_{2}j)(s_{3}k)}=\frac{\epsilon_{ijk}}{2\sqrt2\,a_{1}a_{2}a_{3}}\Big[h+s_{1}a_{i}^{2}+s_{2}a_{j}^{2}+s_{3}a_{k}^{2}\Big]\,,\qquad s=+1\ (\text{barred})\,,\ s=-1\ (\text{unbarred})\,,
\label{twistflux}
\end{equation}
for $\{i,j,k\}=\{1,2,3\}$. These are the two torsionful connections of the sphere projected onto the chiral sectors: on the round sphere, $a_{i}=a$, $F_{\ov a\un b\un c}\propto h-a^{2}$ and $F_{\un a\ov b\ov c}\propto h+a^{2}$, so that at $a^{2}=|h|$ one of them vanishes and the other is the Maurer--Cartan connection. Since the identification deforms only the barred sector, the two signs of $h$ are inequivalent; we take $h>0$ unless stated otherwise. All spatial flat derivatives annihilate the fluxes and $D_{\un0}=D_{\ov0}=\frac{1}{\sqrt2}\cD$ with $\cD=n^{-1}\partial_{t}$, so everything in section \ref{sec:cubic} can be evaluated on \eqref{s3ansatz} with the procedure of the cosmological reduction and the expressions \eqref{cosmofluxes}, \eqref{twistflux}; with $f_{IJK}=0$ it reproduces the $T^{9}$ results of section \ref{sec:cosmo} term by term. The connection components entering the identification are
\begin{equation}
F_{\un i\,\ov j\ov k}=\delta^{l}_{\un i}\,\delta^{m}_{\ov j}\,\delta^{n}_{\ov k}\;\frac{\epsilon_{lmn}}{2\sqrt2\,a_{1}a_{2}a_{3}}\big(h-a_{l}^{2}+a_{m}^{2}+a_{n}^{2}\big)\,,\qquad
F_{\un i\,\ov0\ov j}=\frac{1}{\sqrt2}\,\delta^{k}_{\un i}\,\delta^{l}_{\ov j}\,H_{kl}\,,
\label{conncomp}
\end{equation}
with $H_{kl}$ the diagonal matrix of \eqref{cosmofluxes}, and all other components with that index structure vanish.

To include a gauge sector we add an $SU(2)$ gauge field $A_{\mu}{}^{\alpha}$, introduced through the internal components of the extended frame \cite{HK}, with $f_{\alpha\beta\gamma}=g\,\epsilon_{\alpha\beta\gamma}$ and $\kappa_{\alpha\beta}=\delta_{\alpha\beta}$. This is an auxiliary sector, which we turn on to test the identification on the throat with all the components of the barred frame; the gauge group of the heterotic string is not included here (section \ref{sec:conclusions}). We take the left-invariant ansatz
\begin{equation}
A_{\mu}{}^{i}=G(t)\,\sigma^{i}{}_{\mu}\,,\qquad A_{t}{}^{i}=0\,,\qquad F_{\mu\nu}{}^{i}=2\,\partial_{[\mu}A_{\nu]}{}^{i}-g\,\epsilon^{i}{}_{jk}\,A_{\mu}{}^{j}A_{\nu}{}^{k}=-\big(gG^{2}+G\big)\,\epsilon^{i}{}_{jk}\,\sigma^{j}{}_{\mu}\sigma^{k}{}_{\nu}\,,
\label{gaugeansatz}
\end{equation}
for which the twist acquires $f_{\alpha\beta\gamma}$ as a third component and \eqref{SSflux} holds with $E^{I}{}_{A}(t)\in O(10,13)$. With the index split as $V^{I}=(V^{i},V_{i},V^{\alpha})$ on the sphere and gauge directions, and with $A_{i}{}^{\alpha}=G\,\delta_{i}^{\alpha}$ the components of the gauge field in the left-invariant frame, its non-trivial components are
\begin{align}
E^{I}{}_{\un a}&=\frac{1}{\sqrt2}\Big(e_{a}{}^{i}\,,\,-e_{ai}-\tfrac12A_{i\gamma}A_{j}{}^{\gamma}e_{a}{}^{j}\,,\,-A_{j}{}^{\alpha}e_{a}{}^{j}\Big)\,,\qquad
E^{I}{}_{\ov a}=\frac{1}{\sqrt2}\Big(e_{a}{}^{i}\,,\,e_{ai}-\tfrac12A_{i\gamma}A_{j}{}^{\gamma}e_{a}{}^{j}\,,\,-A_{j}{}^{\alpha}e_{a}{}^{j}\Big)\,,\nonumber\\
E^{I}{}_{\ov\alpha}&=\Big(0\,,\,A_{i\alpha}\,,\,\delta^{\beta}_{\alpha}\Big)\,,
\label{frameG}
\end{align}
where $e_{a}{}^{i}=a^{-1}\delta_{a}^{i}$ and $e_{ai}=a\,\delta_{ai}$ on the round sphere, and the barred flat index runs over the directions $\ov a$ and $\ov\alpha$. The field strength vanishes at $G=0$ and at the flat connection $G=-1/g$, whose Chern--Simons terms do not: the gauge-invariant three-form, which contains the Chern--Simons terms of the gauge field, is
\begin{align}
\tilde H_{\mu\nu\rho}&=\bar H_{\mu\nu\rho}-3\,A_{[\mu}{}^{i}\,\partial_{\nu}A_{\rho]i}+g\,\epsilon_{ijk}\,A_{\mu}{}^{i}A_{\nu}{}^{j}A_{\rho}{}^{k}=-\tilde h\,\epsilon_{ijk}\,\sigma^{i}{}_{\mu}\sigma^{j}{}_{\nu}\sigma^{k}{}_{\rho}\,,\nonumber\\
\tilde h&=h-\tfrac32G^{2}-gG^{3}\,,\qquad \tilde h\big|_{G=-1/g}=h-\frac{1}{2g^{2}}\,.
\label{Htilde}
\end{align}
Field-independent constants proportional to $f_{\alpha\beta\gamma}f^{\alpha\beta\gamma}$ and their higher-order analogues are dropped throughout.

The reduced action follows by evaluating the Lagrangians of section \ref{sec:cubic} on these fluxes. At two derivatives, up to a total derivative,
\begin{equation}
\cL_{0}=n\,e^{-\Phi}\Big[-(\cD\Phi)^{2}+\sum_{i=1}^{3}H_{i}^{2}+\sum_{m=4}^{9}H_{m}^{2}+V_{0}\Big]\,,\qquad
V_{0}=\frac{2\sum_{i<j}a_{i}^{2}a_{j}^{2}-\sum_{i}a_{i}^{4}-h^{2}}{2\,a_{1}^{2}a_{2}^{2}a_{3}^{2}}\,,
\label{L0s3}
\end{equation}
the Bianchi IX potential together with $-\frac{1}{12}H^{2}$. The higher-order Lagrangians are polynomials in $H_{i}$, $H_{m}$, $\cD\Phi$, $\cD\ln n$, their time derivatives, $h$ and the scale factors of the sphere. We display the static potential $V=V_{0}+b\,V_{1}+b^{2}V_{2}+b^{3}V_{3}$ of the round sphere without gauge field, with $u=a^{2}/h$ and $b=-\ap$,
\begin{align}
h^{2}V_{1}={}&\frac{3}{32u^{2}}+\frac{5}{8u^{3}}+\frac{9}{16u^{4}}-\frac{3}{8u^{5}}-\frac{13}{32u^{6}}\,,\nonumber\\
h^{3}V_{2}={}&-\frac{1}{32u^{3}}-\frac{21}{64u^{4}}-\frac{3}{16u^{5}}+\frac{37}{32u^{6}}+\frac{33}{32u^{7}}-\frac{45}{64u^{8}}-\frac{11}{16u^{9}}\,,
\label{Vk}\\
h^{4}V_{3}={}&\frac{27}{2048u^{4}}+\frac{75}{256u^{5}}+\frac{73}{512u^{6}}-\frac{543}{256u^{7}}-\frac{1815}{1024u^{8}}+\frac{949}{256u^{9}}+\frac{1761}{512u^{10}}-\frac{465}{256u^{11}}-\frac{3605}{2048u^{12}}\,,\nonumber
\end{align}
for the orientation $h>0$; the terms odd in $h$ distinguish the two orientations. The potential of the squashed sphere at order $b$ is given in appendix \ref{app:bix}. These potentials are scheme dependent, since the scale factors can be redefined by terms built from the curvature and the flux \cite{Tseytlin93}; the quantities extracted next are not, because they are fixed by the dilaton gradient at infinity.

On the round sphere, $a_{i}=a$, the fluxes \eqref{twistflux} are
\begin{align}
F_{\un i\ov j\ov k}&=p\,\delta^{l}_{\un i}\,\delta^{m}_{\ov j}\,\delta^{n}_{\ov k}\,\epsilon_{lmn}\,,\qquad
F_{\ov i\un j\un k}=q\,\delta^{l}_{\ov i}\,\delta^{m}_{\un j}\,\delta^{n}_{\un k}\,\epsilon_{lmn}\,,\qquad
F_{\un i\un j\un k}=r\,\delta^{l}_{\un i}\,\delta^{m}_{\un j}\,\delta^{n}_{\un k}\,\epsilon_{lmn}\,,\nonumber\\
p&=\frac{h+a^{2}}{2\sqrt2\,a^{3}}\,,\qquad q=\frac{h-a^{2}}{2\sqrt2\,a^{3}}\,,\qquad r=2q-p\,,
\label{pqr}
\end{align}
and $F_{\ov i\ov j\ov k}$ does not appear. The potentials \eqref{Vk} can be reproduced symbolically from these constants; the intermediate steps, including the list of the terms of the action that contribute, are given in appendix \ref{sec:throatsteps}.

With the gauge field, the fluxes follow from \eqref{SSflux} and \eqref{frameG}. The constants $p$, $q$ and $r$ are given by \eqref{pqr} with $h$ replaced by $\tilde h$ of \eqref{Htilde}, and the components with barred indices along the gauge directions are
\begin{align}
F_{\ov\alpha\un j\un k}&=\ell\,\delta^{l}_{\ov\alpha}\,\delta^{m}_{\un j}\,\delta^{n}_{\un k}\,\epsilon_{lmn}\,,\qquad
F_{\un i\ov j\ov\alpha}=\ell\,\delta^{l}_{\un i}\,\delta^{m}_{\ov j}\,\delta^{n}_{\ov\alpha}\,\epsilon_{lmn}\,,\qquad
F_{\un i\ov\alpha\ov\beta}=\hat p\,\delta^{l}_{\un i}\,\delta^{m}_{\ov\alpha}\,\delta^{n}_{\ov\beta}\,\epsilon_{lmn}\,,\nonumber\\
\ell&=\frac{G\,(1+gG)}{2a^{2}}\,,\qquad \hat p=-\frac{g\,G}{\sqrt2\,a}\,,
\label{pqrG}
\end{align}
where the ansatz identifies the gauge directions with the sphere directions. The constant $\ell$ is proportional to the field strength, and $\hat p$ to the gauge field, which enters as the component along the gauge directions of the connection $F_{\un a\ov b\ov c}$ of the identification. The potential is obtained from the same terms of the action as without gauge field, with each barred index running over the sphere and the gauge directions (appendix \ref{sec:throatsteps}). At two derivatives,
\begin{equation}
V_{0}=2r^{2}-6q^{2}-6\ell^{2}=\frac{3a^{4}-\tilde h^{2}}{2a^{6}}-\frac{3\,G^{2}(1+gG)^{2}}{2a^{4}}\,,
\label{V0G}
\end{equation}
and $V_{1}$, $V_{2}$ and $V_{3}$ are the polynomials \eqref{VpqrG} in $p$, $q$, $r$, $\ell$ and $\hat p$.

\paragraph*{Transformations and brackets on the ansatz.}\label{sec:s3sym}
We take left-invariant parameters $\Lambda_{\ov A\ov B}(t)$, which is the class compatible with the symmetry of the ansatz, and display their components on the time and sphere directions,
\begin{equation}
\mu_{i}=\delta_{i}^{\ov j}\,\Lambda_{\ov0\,\ov j}\,,\qquad \lambda_{i}=\tfrac12\,\epsilon_{i}{}^{jk}\,\delta_{j}^{\ov l}\,\delta_{k}^{\ov m}\,\Lambda_{\ov l\ov m}\,,
\label{lamparam}
\end{equation}
the torus components behaving in the same way. In every term of $\Delta^{(n)}$ the free barred index is carried by a flat derivative, and on the ansatz the only non-vanishing flat derivative is $D_{\ov0}$. Then the deformation has a single component, $\Delta^{(n)}{}_{\un b}{}^{\ov0}$, which rotates the unbarred frame vectors into the barred time direction. In other words, it generates the components $g_{t\mu}$ and $B_{t\mu}$ that the ansatz sets to zero. Moreover $\Delta^{(n)}{}_{\un0}{}^{\ov0}=0$ at every order. On the round sphere, in the gauge $n=1$ and with $H=\cD\ln a$,
\begin{align}
\Delta^{(1)}{}_{\un i}{}^{\ov0}={}&b\,\delta^{k}_{\un i}\Big[\frac{h+a^{2}}{4a^{3}}\,\cD\lambda_{k}-\frac12\,H\,\cD\mu_{k}\Big]\,,
\label{D1s3}\\
\Delta^{(2)}{}_{\un i}{}^{\ov0}={}&b^{2}\,\delta^{k}_{\un i}\Big[\frac{(h+a^{2})^{2}(h-a^{2})}{16\,a^{9}}\,\cD\lambda_{k}
+\frac{3h+a^{2}}{8a^{3}}\,H\,\cD^{2}\lambda_{k}-\frac{h}{2a^{3}}\,H^{2}\cD\lambda_{k}
-\frac{(5h-3a^{2})(h+a^{2})}{16\,a^{6}}\,H\,\cD\mu_{k}\nonumber\\
&\quad+\frac14\,\cD H\,\cD^{2}\mu_{k}+\frac18\,H\big(\textstyle\sum_{j}H_{j}^{2}-H^{2}\big)\cD\mu_{k}\Big]\,,
\label{D2s3}
\end{align}
where the sum runs over the nine spatial directions and the last two terms of \eqref{D2s3} are the $T^{9}$ transformation. The cubic term has up to three time derivatives of the parameter. Evaluating the $287$ terms of appendix \ref{app:gs3} on the ansatz, the $29$ terms with two fluxes vanish, and
\begin{align}
\Delta^{(3)}{}_{\un i}{}^{\ov0}={}&b^{3}\,\delta^{k}_{\un i}\Big[\Big(\frac{(h+a^{2})^{2}(h-a^{2})(5h^{2}-a^{4})}{64\,a^{15}}+\frac{9a^{6}+59a^{4}h-33a^{2}h^{2}-131h^{3}}{64\,a^{9}}\,H^{2}\nonumber\\
&\qquad+\frac{h}{32\,a^{3}}\big(24H^{4}-45H^{2}\cD H+7(\cD H)^{2}+8H^{2}{\textstyle\sum_{j}}H_{j}^{2}\big)+\frac{1}{32\,a}\,\cD H\big(H^{2}-\cD H\big)\Big)\cD\lambda_{k}\nonumber\\
&\quad-\Big(\frac{(h+a^{2})(9a^{4}+16a^{2}h-41h^{2})}{64\,a^{9}}+\frac{3h}{32\,a^{3}}\big(14H^{2}-11\cD H+{\textstyle\sum_{j}}H_{j}^{2}\big)\nonumber\\
&\qquad-\frac{1}{32\,a}\big(2H^{2}+\cD H-{\textstyle\sum_{j}}H_{j}^{2}\big)\Big)H\,\cD^{2}\lambda_{k}\nonumber\\
&\quad+\frac{(a^{2}+17h)H^{2}-2(a^{2}+3h)\cD H}{32\,a^{3}}\,\cD^{3}\lambda_{k}\nonumber\\
&\quad-\Big(\frac{43a^{8}-132a^{6}h-318a^{4}h^{2}+188a^{2}h^{3}+331h^{4}}{512\,a^{12}}-\frac{h^{2}}{32\,a^{6}}\big(110H^{2}-34\cD H+5{\textstyle\sum_{j}}H_{j}^{2}\big)\nonumber\\
&\qquad-\frac{h}{16\,a^{4}}\big(4H^{2}+2\cD H+{\textstyle\sum_{j}}H_{j}^{2}\big)+\frac{3}{32\,a^{2}}\big(2H^{2}-2\cD H+{\textstyle\sum_{j}}H_{j}^{2}\big)\Big)H\,\cD\mu_{k}\nonumber\\
&\quad-\frac{(129H^{2}-20\cD H)h^{2}+4(5H^{2}-2\cD H)a^{2}h-(13H^{2}-12\cD H)a^{4}}{64\,a^{6}}\,\cD^{2}\mu_{k}\nonumber\\
&\quad-\frac{1}{64}\Big(3H^{5}-8H^{3}{\textstyle\sum_{j}}H_{j}^{2}-8H^{2}\cD^{2}H-16H(\cD H)^{2}+6H\big({\textstyle\sum_{j}}H_{j}^{2}\big)^{2}+8H{\textstyle\sum_{j}}(\cD H_{j})^{2}\nonumber\\
&\qquad+3H{\textstyle\sum_{j}}H_{j}^{4}+8\,\cD H{\textstyle\sum_{j}}H_{j}\cD H_{j}\Big)\cD\mu_{k}\nonumber\\
&\quad+\frac{1}{16}\Big(6H^{2}\cD H-4H{\textstyle\sum_{j}}H_{j}\cD H_{j}-3\,\cD H{\textstyle\sum_{j}}H_{j}^{2}\Big)\cD^{2}\mu_{k}+\frac{1}{16}\big(H^{3}-2\cD^{2}H\big)\cD^{3}\mu_{k}\Big]\,,
\label{D3s3}
\end{align}
where the sums run over the nine spatial directions and the last three lines, which contain neither $h$ nor the scale factor, are the $T^{9}$ transformation. The dilaton does not appear. The static part of \eqref{D3s3}, together with those of the lower orders, is
\begin{equation}
\Delta_{\un i}{}^{\ov0}\big|_{H=0}=\delta^{k}_{\un i}\Big[\frac{b\,(h+a^{2})}{4a^{3}}+\frac{b^{2}(h+a^{2})^{2}(h-a^{2})}{16\,a^{9}}+\frac{b^{3}(h+a^{2})^{2}(h-a^{2})(5h^{2}-a^{4})}{64\,a^{15}}\Big]\cD\lambda_{k}\,.
\label{Dstatic}
\end{equation}
Every order carries the connection factor $h+a^{2}$ of \eqref{conncomp}, and beyond the first order also $h-a^{2}$.

For the brackets, the generalized vector $\xi_{12}$ of \eqref{xi012} points along the dual time direction, $\xi_{12}^{M}\propto \partial^{M}(\dots)$ with $\partial^{M}\neq0$ only for $M=\tilde t$, and acts trivially on the ansatz, so that $\Lambda_{12}=S_{12}$. In the barred sector all terms of $S_{12}$ beyond $-[\Lambda_{1},\Lambda_{2}]$ carry two free flat derivatives and vanish by antisymmetry, since both must be $D_{\ov0}$. The deformation is in the unbarred sector. With $(\mu_{i},\lambda_{i})$ the components \eqref{lamparam} of $\Lambda_{1}$ and $(\mu'_{i},\lambda'_{i})$ those of $\Lambda_{2}$, its static part through cubic order follows from \eqref{Sprod} and \eqref{Dstatic},
\begin{equation}
S_{12\,\un i\un j}\big|_{H=0}=-\,\delta^{k}_{\un i}\,\delta^{l}_{\un j}\Big[\frac{b^{2}(h+a^{2})^{2}}{16\,a^{6}}+\frac{b^{3}(h+a^{2})^{3}(h-a^{2})}{32\,a^{12}}\Big]\big(\cD\lambda_{k}\,\cD\lambda'_{l}-\cD\lambda_{l}\,\cD\lambda'_{k}\big)\,.
\label{S12static}
\end{equation}
Two left-invariant rotations of the barred frame thus close into $-[\Lambda_{1},\Lambda_{2}]$ plus a rotation of the unbarred sphere directions with parameter proportional to $\cD\lambda_{[i}\,\cD\lambda'_{j]}$, with coefficients built from the connection.

\subsection{Static solutions}
\label{sec:s3throat}

The static solutions have constant $a_{i}$ and a dilaton linear in a spacelike external coordinate $x$; the corresponding reduced action follows from \eqref{s3ansatz} by $t\to ix$, and on a configuration with $n=1$, $a_{i}$ constant and $\Phi=Qx$ no term of order $b$, $b^{2}$, $b^{3}$ with derivatives survives. The field equations reduce to
\begin{equation}
\frac{\partial V}{\partial a_{i}}=0\,,\qquad Q^{2}=V\,,
\label{throateq}
\end{equation}
with $\frac32\ap Q^{2}$ the central charge deficit of the transverse theory. The flux of the two-form in the left-invariant frame, in which the Chern--Simons terms are globally defined, is quantized, $h\int d^{3}x\,\det\big(\sigma^{i}{}_{\mu}\big)=4\pi^{2}\ap\,k$, which with the volume $16\pi^{2}$ of the sphere of radius $2$ gives
\begin{equation}
h=\frac{k\ap}{4}\,,
\label{quant}
\end{equation}
and at two derivatives \eqref{throateq} gives the round sphere with $a^{2}=h$ and $Q^{2}=1/h$, the throat of $k$ fivebranes \cite{CHS}. At this order $\frac32\ap Q^{2}=6/k$, the large-$k$ value of the deficit $3-c$. All statements about levels below refer to this bosonic, left-moving $SU(2)$ current algebra of the heterotic string, with $k$ the flux quantum of the two-form in the left-invariant frame, and with the orientation of the sphere chosen so that $k>0$. With the potentials \eqref{Vk}, for $h>0$ and through order $\ap^{3}$ we obtain
\begin{equation}
a^{2}=h\,,\qquad hQ^{2}=1-\frac{\ap}{2h}+\frac{\ap^{2}}{4h^{2}}-\frac{\ap^{3}}{8h^{3}}\quad\Longrightarrow\quad Q^{2}=\frac{1}{h+\ap/2}\,,\qquad
\frac32\ap Q^{2}=\frac{6}{k+2}=3-\frac{3k}{k+2}\,.
\label{levelshift}
\end{equation}
This is the exact deficit of the $SU(2)$ WZW model at level $k$. In section \ref{sec:exactthroat} we show that \eqref{levelshift} holds to all orders in $\ap$. In other words, the $\ap$ tower of the identification produces the shift $k\to k+2$, while $a^{2}=h$ receives no correction in terms of the metric of the double frame and the squashed directions are not deformed. For $h<0$ the same computation gives $a^{2}=|h|$ and $Q^{2}=1/|h|$ with no correction through $\ap^{3}$, i.e.\ the deficit $6/k$ with $k=4|h|/\ap$. The difference of two units between the two orientations is the one between the levels of the two chiral $SU(2)$ current algebras of the heterotic string on a group manifold, where the two chiralities couple to the two torsionful connections \cite{CHS}.

The $h<0$ result holds to all orders, and the reason is visible in the exact formulation of section \ref{sec:recursion}. The components $F_{\un a\ov b\ov c}$, which are the ones that the identification \eqref{ident} equates with the gauge fields, transform as a connection under the barred Lorentz group, so their vanishing is a frame-dependent statement. On the round sphere at $a^{2}=|h|$ with $h<0$ this connection is the parallelizing connection of the group manifold, for which the left-invariant frame of \eqref{s3ansatz} is parallel, and accordingly in that frame the components $F_{\un i\ov j\ov k}$ of \eqref{conncomp}, proportional to $h+a^{2}$, vanish identically on the whole background. In this frame the identification \eqref{ident}, which determines the gauge components of the extended frame in terms of the connection components $\cF_{\un a\ov{\cB}\ov{\cC}}$ of the extended fluxes, is homogeneous in the gauge components and is solved exactly by setting them to zero, so that $\chi=1$, the extended frame reduces to the undeformed one and the extended action \eqref{fluxaction} reduces to the two-derivative action: the throat is an exact solution, with undeformed symmetry algebra and field equations. The same reasoning shows that every correction to the action is at least quadratic, and every correction to the transformation at least linear, in the connection components or their derivatives, which is what we see explicitly on the $1$, $9$ and $287$ terms of the transformation and the $14$, $224$ and $9688$ terms of the action. For $h>0$ the components \eqref{conncomp} do not vanish in the left-invariant frame: at $a^{2}=h$ the connection is the Maurer--Cartan one, which is also flat but has a non-vanishing Chern--Simons form, \eqref{CSomega}. The first-order term of \eqref{Dstatic} survives, while the second and the third vanish because of the factor $h-a^{2}$, and by \eqref{S12static} the bracket is deformed only at second order,
\begin{equation}
\Delta_{\un i}{}^{\ov0}=\frac{b}{2\sqrt h}\,\delta^{k}_{\un i}\,\cD\lambda_{k}\,,\qquad
S_{12\,\un i\un j}=-\frac{b^{2}}{4h}\,\delta^{k}_{\un i}\,\delta^{l}_{\un j}\,\big(\cD\lambda_{k}\,\cD\lambda'_{l}-\cD\lambda_{l}\,\cD\lambda'_{k}\big)\,,
\end{equation}
and the action is corrected at every order. This is the content of \eqref{levelshift}.

These statements refer to the fields of the double frame in the left-invariant frame of the sphere, and they take a simpler form in terms of the covariant fields of section \ref{sec:sugra}. For $h>0$, with the exact solution of section \ref{sec:exactthroat}, the curvature $\fR_{\mu\nu}{}^{\alpha}$ vanishes, the supergravity metric \eqref{metricredef} on the sphere is the one of the double frame with $a^{2}=h$ replaced by $h+\frac{\ap}{2}$, and the torsionful connection of the covariant fields is $\hw_{\mu}{}^{ij}=-\epsilon^{ij}{}_{k}\,\sigma^{k}{}_{\mu}$, the Maurer--Cartan one, whose Chern--Simons terms in \eqref{HhatB} are $\hO_{\mu\nu\rho}=\frac13\,\epsilon_{ijk}\,\sigma^{i}{}_{\mu}\sigma^{j}{}_{\nu}\sigma^{k}{}_{\rho}$. Then the three-form \eqref{Hhatexact} is $\hat H_{\mu\nu\rho}=-\big(h+\frac{\ap}{2}\big)\,\epsilon_{ijk}\,\sigma^{i}{}_{\mu}\sigma^{j}{}_{\nu}\sigma^{k}{}_{\rho}$. For $h<0$ the connection vanishes and $\hat H_{\mu\nu\rho}=\bar H_{\mu\nu\rho}$. Therefore, if $\hat h$ denotes the absolute value of the coefficient of $\hat H_{\mu\nu\rho}$ and $K$ its flux quantum, for both orientations
\begin{equation}
g_{\mu\nu}=\hat h\,\delta_{ij}\,\sigma^{i}{}_{\mu}\sigma^{j}{}_{\nu}\,,\qquad Q^{2}=\frac{1}{\hat h}\,,\qquad \frac32\ap Q^{2}=\frac{6}{K}\,,\qquad \hat h=\frac{K\ap}{4}\,,
\label{levelinv}
\end{equation}
with $g_{\mu\nu}$ the supergravity metric along the sphere. In terms of the Lorentz-invariant three-form the throat is not corrected, and $K=k+2$ for $h>0$ and $K=k$ for $h<0$. The level shift is then the Chern--Simons contribution that relates the flux of $\hat H_{\mu\nu\rho}$ to the flux of the two-form, and the latter depends on the frame: the left-invariant and the right-invariant frames of the sphere differ by a Lorentz transformation that is not connected to the identity, under which the flux of the two-form changes by two units, while $K$ is invariant.

With the gauge field \eqref{gaugeansatz} the potential is a function of $a$ and $G$, and the static equations are supplemented by $\partial V/\partial G=0$. At two derivatives, from \eqref{V0G},
\begin{equation}
\frac{\partial V_{0}}{\partial G}=-\frac{3\,G\,(1+gG)}{a^{6}}\Big[a^{2}(1+2gG)-\tilde h\Big]\,,
\end{equation}
whose roots are $G=0$, the flat connection $G=-1/g$, which is the standard embedding, and a third branch that merges with $G=0$ at $a^{2}=h$. On the branch $G=-1/g$ we have $\ell=0$ and $\tilde h=h-\frac{1}{2g^{2}}$, and at $a^{2}=\tilde h$ the constants are $q=0$, $r=-p$ and $\hat p=p$, with $p^{2}=1/(2\tilde h)$: the components of the connection of the identification along the sphere and along the gauge directions are equal. The potentials \eqref{VpqrG} are even in $\ell$, and expanding them around this point we find, through order $b^{3}$,
\begin{equation}
V=\frac{2p^{2}}{1-2\,b\,p^{2}}-\frac{8\,p\,q}{(1-2\,b\,p^{2})^{2}}+\dots\,,
\label{VexactG}
\end{equation}
up to terms of second order in $q$, $\ell$ and $\hat p-p$. This is \eqref{Vexact} with $b$ replaced by $2b$, since the two equal blocks of the connection contribute equally. Since $p$ and $q$ depend on $G$ only through $\tilde h$, and $\partial\tilde h/\partial G=-3G(1+gG)$ vanishes at the flat connection, $\partial V/\partial G=0$ holds there, and $\partial V/\partial a=0$ holds at $a^{2}=\tilde h$ as in \eqref{levelshiftexact}. Therefore, through order $\ap^{3}$,
\begin{equation}
G=-\frac1g\,,\qquad a^{2}=h-\frac{1}{2g^{2}}\,,\qquad Q^{2}=\frac{1}{h-\frac{1}{2g^{2}}+\ap}\,,\qquad Q^{2}=\frac{1}{h}\ \ \text{if and only if}\ \ \ap=\frac{1}{2g^{2}}\,,
\label{SE}
\end{equation}
while for any other value of $g$ the gradient is an infinite series. The radius is set by the gauge-invariant flux \eqref{Htilde}, and for $\ap=1/(2g^{2})$ it is $a^{2}=h-\ap$ and the deficit is $6/k$ with $k$ the flux of the two-form: the symmetric-fivebrane throat of \cite{CHS}, uncorrected through order $\ap^{3}$. The relation $\ap=1/(2g^{2})$ ties the normalization of the gauge sector to that of the identification: with $\kappa_{\alpha\beta}=\delta_{\alpha\beta}$ the gauge kinetic term produced by \eqref{fluxaction} is $-\frac14F^{2}$ with no $\ap$ in front, so the canonically normalized gauge field is $A_{\rm phys}=\sqrt{2/\ap}\,A$ and the structure constants $g\epsilon_{\alpha\beta\gamma}$ correspond to a canonically normalized $SU(2)$ precisely when $g^{2}=1/(2\ap)$. This is the most stringent test of the cubic action in this example, since it requires the cancellation of the gauge, Lorentz and two-form contributions order by order.

\section{A Scherk--Schwarz identification on the throat}
\label{sec:ssident}

The background of section \ref{sec:s3} was introduced as a test of the cubic-order action. However, it has a second use, which is the subject of this section: the identification can be imposed directly on it. The computations of section \ref{sec:cubic} are background independent, and their complexity grows so fast with the order that the quartic order is not feasible in that form. On the other hand, the quantities of interest at quartic order, the cosmological coefficients and the $\alpha'^{4}$ term of the level shift, are defined on one-dimensional backgrounds. It is therefore natural to ask whether the recursion of section \ref{sec:recursion} can be run on a one-dimensional background from the start, in the spirit of a generalized Scherk--Schwarz reduction in which the identification is imposed on the twisted frame rather than on the $D$-dimensional one. We show that the cosmological ansatz does not display the mechanism behind the identification, that the throat does, and that through cubic order it reproduces the results of section \ref{sec:s3} from the two-derivative extended theory alone. On the round throat the identification reduces to three functions, which we determine exactly at the solution and to first order around it; this extends the level shift of section \ref{sec:s3throat} to all orders in $\ap$. Finally, we show that the cosmological Lagrangian with its $\ap$ corrections is the limit of vanishing twist of the throat Lagrangian, so that the cosmological coefficients follow from the identification imposed on the throat.

\subsection{The one-dimensional Green--Schwarz mechanism}
\label{sec:nocosmo}
\label{sec:1dGS}

On the cosmological ansatz of section \ref{sec:cosmo} every flux component carries the time index, so the only non-vanishing connection components are the extrinsic curvatures $F_{\un i\ov0\ov j}$, and the identification \eqref{ident} equates the gauge components with boosts, $t_{\tilde\mu}\to t_{\ov0\ov j}$. The commutator of two boosts is a rotation, so the structure constants contracted with three identified components vanish, no Chern--Simons term is generated and the two-form sector is not turned on. The solution of \eqref{ident} is not trivial: the matrix $\chi-1$ and the contraction $D_{C}\cE_{\tilde\mu\un a}\,\cE^{\tilde\mu}{}_{\un b}$ of section \ref{sec:fluxexp} do not vanish, and the expansion of the extended action gives the Lagrangian of section \ref{sec:cosmo}, as we show in section \ref{sec:triangle}. What the ansatz does not display is the symmetry that fixes this expansion. Its residual double Lorentz parameters are the spatial rotations $\lambda_{i}$ of \eqref{lamparam}, and setting the twist to zero in \eqref{D1s3}--\eqref{Dstatic} leaves only the terms in $\cD\mu_{i}$, which involve the boosts that the ansatz does not retain: through cubic order the symmetry restricted to the cosmological class is undeformed, not merely removable by a field redefinition. The reason is that every term of $\Delta^{(n)}{}_{\un i}{}^{\ov0}$ with a rotation parameter requires a flux with two barred spatial indices, which the ansatz does not have, and we expect it to hold at every order, although we have not proved it beyond the third. A one-dimensional formulation in which the deformed symmetry is realized therefore needs $F_{\un i\ov j\ov k}\neq0$, that is, a twist with structure constants.

On the throat the connection components \eqref{conncomp} are non-zero, and section \ref{sec:s3sym} shows what the deformation does with them: at every order it has the single component $\Delta^{(n)}{}_{\un i}{}^{\ov0}$, it does not act on the scalars $a_{i}$, $h$, $n$ or on the dilaton, and it rotates the unbarred sphere directions into the barred time direction, generating the components $g_{ti}$ and $B_{ti}$ that the ansatz sets to zero. These are the vectors $A_{t}{}^{M}$ of the gauged one-dimensional theory obtained by the generalized Scherk--Schwarz reduction, and \eqref{D1s3} is their Green--Schwarz transformation, $\delta A_{t}\propto b\,\omega_{i}{}^{\ov a\ov b}\cD\Lambda_{\ov a\ov b}$ with $\omega$ the connection of \eqref{conncomp}. Therefore, a one-dimensional formulation of the identification needs to keep the vectors: they have no field strength in one dimension, but they carry the whole deformation of the symmetry. It also needs the general left-invariant scalar sector $O(3,3)/O(3)\times O(3)$, on which the rotations $\lambda_{i}(t)$ act. The diagonal ansatz \eqref{s3ansatz} is a further truncation, consistent for the action but not for the symmetry.

The first-order effect of this mechanism is visible without any computation beyond section \ref{sec:s3}. The connection entering the identification is the torsionful connection $\omega^{(-)}$ of the sphere, which on the round sphere in the orthonormal frame $e^{i}{}_{\mu}=a\,\sigma^{i}{}_{\mu}$ reads
\begin{equation}
\omega^{(-)}_{\mu}{}^{ij}=-\frac{a^{2}+h}{2a^{3}}\,\epsilon^{ij}{}_{k}\,e^{k}{}_{\mu}\,,
\end{equation}
and its Lorentz Chern--Simons three-form $\Omega_{\mu\nu\rho}(\omega^{(-)})$, in the normalization in which the gauge Chern--Simons form $3\,A_{[\mu}{}^{i}\,\partial_{\nu}A_{\rho]i}-g\,\epsilon_{ijk}\,A_{\mu}{}^{i}A_{\nu}{}^{j}A_{\rho}{}^{k}$ appears in \eqref{Htilde}, is
\begin{equation}
\Omega_{\mu\nu\rho}(\omega^{(-)})=\frac{(a^{2}+h)^{2}(2a^{2}-h)}{2a^{6}}\;\epsilon_{ijk}\,\sigma^{i}{}_{\mu}\sigma^{j}{}_{\nu}\sigma^{k}{}_{\rho}\,,\qquad
\Omega_{\mu\nu\rho}(\omega^{(-)})\big|_{a^{2}=h}=2\,\epsilon_{ijk}\,\sigma^{i}{}_{\mu}\sigma^{j}{}_{\nu}\sigma^{k}{}_{\rho}\,,
\label{CSomega}
\end{equation}
while $\Omega_{\mu\nu\rho}(\omega^{(+)})$ vanishes at $a^{2}=h$, where $\omega^{(+)}$ vanishes. Then the Green--Schwarz modification $\bar H_{\mu\nu\rho}\to\bar H_{\mu\nu\rho}-\frac{\ap}{4}\,\Omega_{\mu\nu\rho}(\omega^{(-)})$ shifts the flux of the two-derivative throat from $h$ to $h+\frac{\ap}{2}$, which is the first term of \eqref{levelshift}. That is, at first order the level shift is the one-dimensional Chern--Simons shift of the flux by the connection entering the identification, in the same way as the gauge Chern--Simons form shifts it by $-\frac{1}{2g^{2}}$ for the flat gauge connection of \eqref{Htilde}. The higher orders of \eqref{levelshift} do more than shift the flux. Replacing $h$ by $h+\frac{\ap}{2}$ in $V_{0}$ at the fixed radius $a^{2}=h$ reproduces the $\ap$ term of $hQ^{2}$ but not the $\ap^{2}$ one, and solving the two-derivative equations with $h$ replaced by minus the coefficient of $\bar H_{\mu\nu\rho}-\frac{\ap}{4}\Omega_{\mu\nu\rho}(\omega^{(-)})$, which depends on the radius through \eqref{CSomega}, reproduces the $\ap^{2}$ term but not the $\ap^{3}$ one. The higher orders are the resummation produced by the matrix functions of the exact formulation.

\subsection{The identification on the throat}
\label{sec:throatident}
\label{sec:exactthroat}

On the ansatz \eqref{s3ansatz} the identification \eqref{ident} is a finite set of relations among functions of time, which we now write explicitly, as in \cite{BLM2} for the $D$-dimensional case. We restrict to the time and sphere directions; the torus directions behave as on the cosmological ansatz. The vectors with an unbarred sphere index are identified with the components of the extended fluxes along the barred directions of the double space, which by \eqref{FabcGF} are the connection components $F_{\un i\ov j\ov k}$ and $F_{\un i\ov0\ov j}$ of \eqref{conncomp} multiplied by $\chi^{\frac12}$,
\begin{align}
-g\,\cE_{\tilde\mu\un i}\,(t^{\tilde\mu})_{\ov j\ov k}&=\cF_{\un i\ov j\ov k}=(\chi^{\frac12})_{\un i}{}^{\un l}\,F_{\un l\ov j\ov k}\,,\nonumber\\
-g\,\cE_{\tilde\mu\un i}\,(t^{\tilde\mu})_{\ov0\ov j}&=\cF_{\un i\ov0\ov j}=(\chi^{\frac12})_{\un i}{}^{\un l}\,F_{\un l\ov0\ov j}\,,
\label{throatidentE}
\end{align}
and the gauge parameters are identified with the left-invariant Lorentz parameters, which by \eqref{Lamredef} are not redefined in the barred sector,
\begin{equation}
-g\,\xi_{\tilde\mu}\,(t^{\tilde\mu})_{\ov0\ov j}=\Lambda_{\ov0\ov j}\,,\qquad
-g\,\xi_{\tilde\mu}\,(t^{\tilde\mu})_{\ov j\ov k}=\Lambda_{\ov j\ov k}\,,
\label{throatidentxi}
\end{equation}
whose components are the parameters $\mu_{i}$ and $\lambda_{i}$ of \eqref{lamparam}. At leading order $\chi^{\frac12}$ is the identity. The first line of \eqref{throatidentE} then says that the gauge field along the sphere is the torsionful spin connection of the sphere, which is the content of the first-order discussion of section \ref{sec:1dGS}, and the second line that the gauge field along the boosts is the extrinsic curvature, as on the cosmological ansatz. With \eqref{throatidentxi}, the gauge transformation of the vectors becomes the Green--Schwarz transformation of the frame, whose first-order term \eqref{gGS1} is \eqref{D1s3}: the term in $\cD\lambda_{i}$ comes from the first line of \eqref{throatidentE} and the term in $\cD\mu_{i}$ from the second. The remaining components of the extended fluxes, with one or two indices along the internal directions, are determined by \eqref{FabgammaGF} and \eqref{Fint} in terms of the same vectors, so that \eqref{throatidentE} is an implicit equation for them, as in \eqref{identimplicit}. Its solution enters the action through the gauge-invariant contractions of section \ref{sec:fluxexp}.

On the static throat every ingredient of the exact formulation of section \ref{sec:recursion} is algebraic. The fluxes are the constants \eqref{twistflux}--\eqref{conncomp} with $H_{i}=0$, the flat derivatives of all fields vanish, and the extended frame is a constant element of the extended duality group built from these constants through the matrix functions $\chi^{\pm1/2}$, their analogues for the internal directions and the traces of generators solved with the cyclic relation. The terms of the flux decomposition that carry derivatives of the matrix functions, which were the new and most subtle ingredient of the cubic order in section \ref{sec:counting}, do not contribute. On the round throat, $a_{i}=a$, the fluxes along the sphere are the constants \eqref{pqr} and the background is invariant under the simultaneous rotation of the three directions of the sphere. The gauge-invariant contractions of section \ref{sec:fluxexp} then reduce to three functions of $p$, $q$ and $b$,
\begin{align}
\cE_{\tilde\mu\un i}\cE^{\tilde\mu}{}_{\un j}&=y\,\delta^{k}_{\un i}\,\delta^{l}_{\un j}\,\delta_{kl}\,,\qquad g\,f^{\tilde\mu\tilde\nu\tilde\rho}\,\cE_{\tilde\mu\un i}\cE_{\tilde\nu\un j}\cE_{\tilde\rho\un k}=z\,\delta^{l}_{\un i}\,\delta^{m}_{\un j}\,\delta^{n}_{\un k}\,\epsilon_{lmn}\,,\nonumber\\
\Xi_{\tilde\mu\un i\un j}\,\Xi^{\tilde\mu\un i\un j}&=\xi\,,\qquad \chi^{\frac12}\big|_{S^{3}}=\rho\,,\quad \rho^{2}=1+y\,,
\label{yzxi}
\end{align}
while the contractions that contain a flat derivative of the vectors vanish, and \eqref{Rblocks} becomes the potential
\begin{equation}
V=-6\rho^{4}q^{2}-4\big(\rho^{3}r+z\big)^{2}+6\rho^{4}r^{2}-\xi\,.
\label{Vyzxi}
\end{equation}
The non-vanishing objects in \eqref{Rblocks} are $\cF_{\ov i\un j\un k}=\rho^{2}q\,\delta^{l}_{\ov i}\,\delta^{m}_{\un j}\,\delta^{n}_{\un k}\,\epsilon_{lmn}$, $\cF_{\un i\un j\un k}=(\rho^{3}r+z)\,\delta^{l}_{\un i}\,\delta^{m}_{\un j}\,\delta^{n}_{\un k}\,\epsilon_{lmn}$, $\Psi_{\un i\un j\un k}=-\rho^{2}r\,\delta^{l}_{\un i}\,\delta^{m}_{\un j}\,\delta^{n}_{\un k}\,\epsilon_{lmn}$ and $\Pi_{\tilde\mu\un i\un j}\,\Pi^{\tilde\mu\un i\un j}=\xi$. Evaluating the expansions of section \ref{sec:fluxexp} on \eqref{pqr} gives, through cubic order,
\begin{align}
y&=b\,p^{2}+b^{2}p^{2}\big(p^{2}+4pq+2q^{2}\big)+b^{3}p^{2}\big(p^{4}+16p^{3}q+46p^{2}q^{2}+32pq^{3}+4q^{4}\big)\,,\nonumber\\
z&=b\,p^{3}+\tfrac32\,b^{2}p^{3}\big(p+2q\big)^{2}+b^{3}p^{3}\big(\tfrac{15}{8}p^{4}+27p^{3}q+102p^{2}q^{2}+108pq^{3}+24q^{4}\big)\,,\nonumber\\
\xi&=6\,b\,p^{4}+12\,b^{2}p^{4}\big(p^{2}+4pq+6q^{2}\big)+6\,b^{3}p^{4}\big(3p^{4}+40p^{3}q+184p^{2}q^{2}+256pq^{3}+82q^{4}\big)\,,
\label{yzxi3}
\end{align}
and \eqref{Vyzxi} with \eqref{yzxi3} is the potential \eqref{Vk}. The identification on the round throat is therefore a statement about three functions.

The potential can also be obtained without the expansions of section \ref{sec:fluxexp}, by evaluating the expansion of the extended action directly. The expansion of the extended action to order $(1/g^{2})^{n}$, before any of the reductions of section \ref{sec:cubic}, is a sum of products of fluxes. We evaluate each of them on the throat and convert $1/g^{2}$ to $b$ through \eqref{bdef}. The result is independent of $X_{R}$ at every order, as it is in $D$ dimensions, and it is
\begin{equation}
V=V_{0}+b\,V_{1}+b^{2}V_{2}+b^{3}V_{3}
\label{Vident}
\end{equation}
with precisely the potentials \eqref{Vk}, coefficient by coefficient. Nothing of sections \ref{sec:cubic} and \ref{sec:s3action} enters this computation: neither the $9688$-term action, nor the Bianchi and strong-constraint reductions, nor the reduction of the action on the ansatz. Through second order the expansion of the extended action is available in closed form \cite{BLM2}, so the agreement at orders $b$ and $b^{2}$ can be verified directly from those expressions and the fluxes \eqref{conncomp}; at order $b^{3}$ the expansion is the one that produced $\cR^{(3,0)}$, and the agreement is a consistency check between its reduction to a basis and its direct evaluation. The identification imposed on the throat produces the throat potential directly from the two-derivative extended theory, and what it produces agrees with the reduction of the background-independent result.

This is the main computational advantage. The background-independent recursion at order $b^{n}$ requires the reduction to a basis of the expression obtained from the expansion, and the control of its invariance, and both steps are what makes the quartic order inaccessible in that form. On the throat this expression is all that is needed, and its evaluation is a finite number of replacements of fluxes by constants; the quartic order requires the order $g^{-8}$ of the expansion of the extended action and nothing else. The same holds for the time-dependent ansatz, where the only derivative is $\cD$ and the Lagrangians are polynomials in a few functions of $t$, and where the cosmological Lagrangian is recovered as the limit in which the twist is set to zero, as we show in section \ref{sec:triangle}. The order of operations is reversed with respect to sections \ref{sec:cubic} and \ref{sec:s3}: we reduce first and identify afterwards.

\paragraph*{The exact equations.} On the static round throat the identification can be imposed exactly, and around the solution of section \ref{sec:s3throat} it can be solved in closed form. Let $\cF_{i\,\ov{\cB}\ov{\cC}}=\delta_{i}^{\un j}\,\cF_{\un j\ov{\cB}\ov{\cC}}$, $i=1,2,3$, with the indices $\ov{\cB}$, $\ov{\cC}$ on the extended barred space, which is the sum of the barred double directions and of the internal directions, and let $\cE_{i\,\tilde\mu}=\delta_{i}^{\un j}\,\cE_{\tilde\mu\un j}$ and $\cE_{i\,\ov\alpha}=e^{\tilde\mu}{}_{\ov\alpha}\,\cE_{i\,\tilde\mu}$. On the static throat the decomposition formulas give its components as
\begin{align}
\cF_{\un i\ov j\ov k}&=\rho\,p\,\delta^{l}_{\un i}\,\delta^{m}_{\ov j}\,\delta^{n}_{\ov k}\,\epsilon_{lmn}\,,\qquad
\cF_{\un i\ov j\ov\alpha}=-\rho\,q\,\delta^{l}_{\ov j}\,\delta^{m}_{\un k}\,\delta^{n}_{\un i}\,\epsilon_{lmn}\,\cE_{\ov\alpha}{}^{\un k}\,,\nonumber\\
\cF_{\un i\ov\alpha\ov\beta}&=g\,\delta^{l}_{\un i}\,(\Box^{\frac12})_{\ov\alpha}{}^{\ov\gamma}\,f_{\ov\gamma\ov\delta}{}^{\ov\epsilon}\,\cE_{l\,\ov\epsilon}\,(\Box^{\frac12})^{\ov\delta}{}_{\ov\beta}+\rho\,r\,\delta^{l}_{\un i}\,\delta^{m}_{\un j}\,\delta^{n}_{\un k}\,\epsilon_{lmn}\,\cE_{\ov\alpha}{}^{\un j}\cE_{\ov\beta}{}^{\un k}\,,
\label{throatblocks}
\end{align}
the last one being \eqref{Fint} without its derivative terms, in which $g\,f_{\ov\alpha\ov\beta}{}^{\ov\gamma}\,\cE_{i\,\ov\gamma}$ is the adjoint action on the gauge algebra of the vector that \eqref{ident} associates with $\cF_{i\,\ov{\cB}\ov{\cC}}$. The identification and the completeness relation of the generators \eqref{generators} imply, for any two elements $A_{\ov{\cB}\ov{\cC}}$, $B_{\ov{\cB}\ov{\cC}}$ of the extended barred Lorentz algebra, with the associated vectors $e(A)_{\tilde\mu}$ and adjoint actions $\hat A_{\ov\alpha\ov\beta}$ of section \ref{sec:counting},
\begin{align}
e(A)_{\tilde\mu}\,e(B)^{\tilde\mu}&=-\frac{1}{g^{2}X_{R}}\,A_{\ov{\cB}}{}^{\ov{\cC}}B_{\ov{\cC}}{}^{\ov{\cB}}\,,\qquad
\hat A_{\ov\alpha}{}^{\ov\beta}\,\hat B_{\ov\beta}{}^{\ov\alpha}=\frac{1}{X_{R}}\,A_{\ov{\cB}}{}^{\ov{\cC}}B_{\ov{\cC}}{}^{\ov{\cB}}\,,\nonumber\\
g\,f_{\tilde\mu}{}^{\tilde\nu\tilde\rho}\,e(A)_{\tilde\nu}\,e(B)_{\tilde\rho}&=-e(C)_{\tilde\mu}\,,\qquad C_{\ov{\cB}\ov{\cC}}=A_{\ov{\cB}}{}^{\ov{\cD}}B_{\ov{\cD}\ov{\cC}}-B_{\ov{\cB}}{}^{\ov{\cD}}A_{\ov{\cD}\ov{\cC}}\,,
\label{tracerules}
\end{align}
where the indices $\ov{\cB}$, $\ov{\cC}$, $\ov{\cD}$ run over the extended barred space and $\ov\alpha$, $\ov\beta$ over the internal directions; the second relation, which also holds for three adjoint actions, is the cyclic relation of \cite{BLM2}. Since $\cE_{i\,\tilde\mu}=e(\cF_{i})_{\tilde\mu}$, equations \eqref{throatblocks} and \eqref{tracerules} are a closed system for $\cF_{i\,\ov{\cB}\ov{\cC}}$. Let $\mathfrak h$ be the subspace of the gauge algebra spanned by $\cE_{1\,\tilde\mu}$, $\cE_{2\,\tilde\mu}$, $\cE_{3\,\tilde\mu}$. By \eqref{yzxi}, $\Box_{\tilde\mu\tilde\nu}$ is equal to $\rho^{2}\kappa_{\tilde\mu\tilde\nu}$ on $\mathfrak h$ and to $\kappa_{\tilde\mu\tilde\nu}$ on its orthogonal complement, and if $s$ denotes the coefficient of the projection of the adjoint action on $\mathfrak h$, $-g\,f_{\tilde\mu}{}^{\tilde\nu\tilde\rho}\,\cE_{i\,\tilde\nu}\,\cE_{j\,\tilde\rho}\big|_{\mathfrak h}=s\,\epsilon_{ij}{}^{k}\,\cE_{k\,\tilde\mu}$, then
\begin{equation}
z=-s\,y\,,\qquad \cF_{i\,\ov\alpha\ov\beta}\big|_{\mathfrak h}=\frac{\kappa}{s}\,g\,f_{\ov\alpha\ov\beta}{}^{\ov\gamma}\,\cE_{i\,\ov\gamma}\big|_{\mathfrak h}\,,\qquad \kappa=\rho^{2}s-\rho\,r\,y\,.
\label{kappadef}
\end{equation}

\paragraph*{The solution at $a^{2}=h$.} At $q=0$ the mixed components in \eqref{throatblocks} vanish and $r=-p$. Then $\kappa=s$ is a solution of \eqref{kappadef} with $s=-\rho p$: the components along the internal directions are the adjoint action on the whole gauge algebra, and the $\cF_{i\,\ov{\cB}\ov{\cC}}$ close into
\begin{equation}
\cF_{i\,\ov{\cB}}{}^{\ov{\cD}}\,\cF_{j\,\ov{\cD}\ov{\cC}}-\cF_{j\,\ov{\cB}}{}^{\ov{\cD}}\,\cF_{i\,\ov{\cD}\ov{\cC}}=-\rho\,p\,\epsilon_{ij}{}^{k}\,\cF_{k\,\ov{\cB}\ov{\cC}}\,,
\label{so3}
\end{equation}
an $so(3)$ algebra that acts on the extended barred space through the vector representation on the barred sphere directions and through the adjoint action on the internal directions. The contraction over the internal directions is then $1/X_{R}$ times the contraction over the extended barred space, so that
\begin{equation}
\cF_{i\,\ov{\cB}}{}^{\ov{\cC}}\,\cF_{j\,\ov{\cC}}{}^{\ov{\cB}}=-2\rho^{2}p^{2}\,\delta_{ij}+\frac{1}{X_{R}}\,\cF_{i\,\ov{\cB}}{}^{\ov{\cC}}\,\cF_{j\,\ov{\cC}}{}^{\ov{\cB}}
\quad\Longrightarrow\quad
y=\frac{2}{g^{2}(X_{R}-1)}\,\rho^{2}p^{2}=b\,\rho^{2}p^{2}\,,
\label{yexact}
\end{equation}
which is the origin of the combination \eqref{bdef} on this background. With $\rho^{2}=1+y$, and using \eqref{so3} in \eqref{tracerules},
\begin{equation}
\rho^{2}=\frac{1}{1-b\,p^{2}}\,,\qquad y=b\,(\rho p)^{2}\,,\qquad z=b\,(\rho p)^{3}\,,\qquad \xi=6\,b\,(\rho p)^{4}\,,
\label{closedq0}
\end{equation}
in agreement with \eqref{yzxi3} at $q=0$. The identified gauge field is the connection rescaled by $\rho$, and the rules \eqref{leadingrules} hold exactly with $p$ replaced by $\rho p$. In \eqref{Vyzxi}, $\rho^{3}r+z=-\rho p$ and
\begin{equation}
V\big|_{q=0}=2\rho^{2}p^{2}=\frac{2p^{2}}{1-b\,p^{2}}\,.
\label{Vq0}
\end{equation}

\paragraph*{First order in $q$.} The field equation $\partial V/\partial a=0$ requires the terms linear in $q$. At this order the mixed components do not contribute to the traces of two and three matrices, which contain them quadratically, and the components along the internal directions differ from the adjoint action only on $\mathfrak h$. Splitting the traces into the barred sphere directions, $\mathfrak h$ and the rest, and using \eqref{tracerules}, one finds
\begin{equation}
y=b\big(\rho^{2}p^{2}+\kappa^{2}-s^{2}\big)\,,\qquad z=b\big(\rho^{3}p^{3}-\kappa^{3}+s^{3}\big)\,,\qquad \xi=\frac{6z^{2}}{y}\,,
\label{firstordereqs}
\end{equation}
up to terms of order $q^{2}$, which together with \eqref{kappadef} determine $y$, $z$, $\xi$ and $s$. With $w=b\,p^{2}$ and $\rho^{2}=1/(1-w)$ the solution is
\begin{equation}
y=w\rho^{2}+\frac{4\,b\,w\,\rho^{4}}{1-2w}\,p\,q\,,\qquad
z=b\,(\rho p)^{3}+\frac{6\,b\,w\,\rho^{5}}{1-2w}\,p^{2}q\,,\qquad
\xi=6\,b\,(\rho p)^{4}+\frac{48\,b\,w\,\rho^{6}}{1-2w}\,p^{3}q\,,
\label{firstordersol}
\end{equation}
which reproduces the terms linear in $q$ of \eqref{yzxi3}. The poles at $w=\frac12$ cancel in the potential,
\begin{equation}
V=\frac{2p^{2}}{1-b\,p^{2}}-\frac{8\,p\,q}{(1-b\,p^{2})^{2}}+O(q^{2})\,.
\label{Vexact}
\end{equation}

\paragraph*{The level shift to all orders.} From \eqref{pqr}, $\partial_{a}p=-\sqrt2/h$ and $\partial_{a}q=-1/(\sqrt2h)$ at $a^{2}=h$, so \eqref{Vexact} gives
\begin{equation}
\frac{\partial V}{\partial a}\Big|_{a^{2}=h}=\frac{4p}{(1-b\,p^{2})^{2}}\Big(\partial_{a}p-2\,\partial_{a}q\Big)=0\,,\qquad
Q^{2}=V\big|_{a^{2}=h}=\frac{1}{h-\frac b2}=\frac{1}{h+\frac{\ap}{2}}\,,
\label{levelshiftexact}
\end{equation}
where we used $p^{2}=1/(2h)$ at $a^{2}=h$, and the variations that deform the sphere away from the round one vanish at the round point by symmetry. Hence \eqref{levelshift} holds to all orders in $\ap$. The mechanism is \eqref{yexact}. On the solution the connection entering the identification generates an $so(3)$ algebra, the internal directions carry its adjoint representation, and the sum over the internal directions turns $p^{2}$ into $\rho^{2}p^{2}$ with $\rho^{2}=h/(h+\frac{\ap}{2})$, which is the ratio of the classical and exact levels. The same factor relates the two metrics: by \eqref{metricredef} the supergravity metric on the sphere has $a^{2}/\rho^{2}=h+\frac{\ap}{2}=1/Q^{2}$ in the place of $a^{2}$, which is \eqref{levelinv}.

Equations \eqref{closedq0} and \eqref{firstordersol} also give the first terms of the quartic order on this background without further computation: the coefficients of $b^{4}$ are $y_{4}=p^{8}+44\,p^{7}q$, $z_{4}=\frac{35}{16}p^{9}+\frac{321}{4}p^{8}q$, $\xi_{4}=24\,p^{10}+768\,p^{9}q$ and $V_{4}=2p^{10}-40\,p^{9}q$, up to terms of order $q^{2}$. Away from $q=0$ the $\cF_{i\,\ov{\cB}\ov{\cC}}$ do not close into a finite-dimensional algebra, and the terms of order $q^{2}$ and higher require the mixed components in \eqref{throatblocks} and the components of the commutators outside $\mathfrak h$; they can be obtained order by order in $q$ in the same way.

\paragraph*{Comparison with the background-independent procedure.}\label{sec:comparison} Table \ref{tab:comparison} compares the identification on the round throat with the procedure of section \ref{sec:cubic} at the same order. In $D$ dimensions the solution of the identification is a set of tensors built from the fluxes and their flat derivatives, which have to be reduced to a basis with the identities \eqref{idsdouble}, and the size of the expressions is what limits the order that can be reached. On the round throat it consists of three functions of the constants $p$, $q$, $r$, with $r=2q-p$, and around the solution they are known to all orders, which has no analogue in the background-independent formulation.

\begin{table}[t]
\centering
\renewcommand{\arraystretch}{1.3}
\begin{tabular}{p{4.0cm}p{6.0cm}p{5.6cm}}
\toprule
 & Background independent (section \ref{sec:cubic}) & Round throat (section \ref{sec:throatident})\\
\midrule
Input & generalized frame and dilaton in $D$ dimensions & the constants $p$, $q$, $r$, with $r=2q-p$\\
Gauge-invariant contractions & $\chi$, the contractions \eqref{WZdef} and \eqref{PiPi} & $y$, $z$, $\xi$\\
Cubic-order terms of the contractions & $440$, $1168$, $2907$ and $5033$ terms for the first four & one polynomial each, \eqref{yzxi3}\\
Flat derivatives & up to six & none\\
Identities & commutator, Bianchi and strong constraint & none\\
Cubic-order action & $\cR^{(3,0)}$, with $9688$ terms & $V_{3}$, with nine terms\\
All orders & not available & closed form at the solution and to first order around it, \eqref{closedq0} and \eqref{firstordersol}\\
Fourth order & intermediate contractions of order $10^{6}$ & evaluation of the order $g^{-8}$ of the extended action on constants\\
\bottomrule
\end{tabular}
\caption{The identification at cubic order in the background-independent formulation and on the round throat.}
\label{tab:comparison}
\end{table}

\subsection{From the throat to the cosmological $\ap$ corrections}
\label{sec:triangle}

Let us now discuss the main point of the proposal. The mechanism of the identification is not visible on the cosmological ansatz (section \ref{sec:nocosmo}), but the cosmological class is contained in the throat: the $\ap$ corrections of the cosmological Lagrangian are the limit of vanishing twist of the $\ap$ corrections of the throat Lagrangian. Since the latter follow from the identification imposed on the throat, where the mechanism is realized, this gives a way to obtain the cosmological coefficients from the two-derivative extended theory without the background-independent action.

We consider the time-dependent ansatz \eqref{s3ansatz} without gauge field. On it the expansion of the extended action of section \ref{sec:throatident} is evaluated in the same way as on the static throat, the only derivative being $\cD$, and the result is a Lagrangian
\begin{equation}
\cL=\cL_{0}+b\,\cL_{1}+b^{2}\cL_{2}+b^{3}\cL_{3}\,,
\label{Ltd}
\end{equation}
in which $\cL_{0}$ is \eqref{L0s3} and each $\cL_{k}$ is $n\,e^{-\Phi}$ times a polynomial in $H_{i}$, $H_{m}$, $\cD\Phi$ and their derivatives, and in the algebraic fluxes \eqref{twistflux}; it coincides with the reduction of $\cR^{(k,0)}$ on the same ansatz. The dependence on the twist is easily isolated. Every algebraic flux \eqref{twistflux} is a sum of terms of degree $-1$ and $-3$ in the scale factors of the sphere, while the fluxes \eqref{cosmofluxes} depend on them only through $H_{i}$. Therefore each $\cL_{k}$ splits as
\begin{equation}
\cL_{k}=n\,e^{-\Phi}\Big[\cL_{k}^{\rm cosm}\big(H,\cD\Phi,\cD H,\dots\big)+\cL_{k}^{\rm twist}\Big]\,,
\label{split}
\end{equation}
where every term of $\cL_{k}^{\rm twist}$ carries a negative power of the scale factors of the sphere and $\cL_{k}^{\rm cosm}$ carries none. Setting the twist to zero, $f_{IJK}\to0$, is the same as taking the limit of large sphere, $a_{i}\to\lambda a_{i}$ with $\lambda\to\infty$ at fixed $H_{i}$ and $h$, and it leaves $\cL_{k}^{\rm cosm}$. This is the Lagrangian of the cosmological ansatz \eqref{ansatz} with nine scale factors, three of which descend from the sphere. At first order it is \eqref{L1cosm}. At order $b^{3}$ we find that $\cL_{3}^{\rm cosm}$ agrees term by term with the reduction of $\cR^{(3,0)}$ on \eqref{ansatz}.

The coefficients of \eqref{HZ} then follow from the steps of appendix \ref{sec:cosmosteps}: the redefinitions \eqref{redef1} and \eqref{redef2} and the lowest-order equations \eqref{eomcosm} bring the Lagrangian to the canonical form \eqref{Lcanon}, with no term in $\sum_{i}H_{i}^{6}$ or in $\sum_{i}H_{i}^{8}$, which gives the coefficients \eqref{cosmoresult}. The cosmological Lagrangian at cubic order is thus obtained from the identification imposed on the throat, which closes the diagram of figure \ref{fig:triangle}.

The terms of second and cubic order of \eqref{Ltd} are essential for this result, even in the limit in which the twist is set to zero. If the expansion is truncated at $\cL_{1}$ or at $\cL_{2}$, the same procedure gives the first three coefficients of \eqref{Lcanon} unchanged, while the coefficient of the double-trace term becomes
\begin{equation}
\frac{15}{512}\ \to\ -\frac{25}{512}\quad(\text{through }\cL_{1})\,,\qquad \frac{15}{512}\ \to\ \frac{111}{512}\quad(\text{through }\cL_{2})\,.
\label{truncations}
\end{equation}
The first value is the effect of the iteration of the first-order redefinitions alone, and the difference between the second and the complete result, $-\frac{3}{16}$, is the contribution of $\cL_{3}^{\rm cosm}$ evaluated with \eqref{eomcosm}. Hence the limit of the throat Lagrangian at cubic order contains information that is not determined by the lower orders: the cubic terms fixed by the deformed symmetry on the throat are essential on the cosmological class as well, where that symmetry is not visible.

The procedure that we propose for the higher orders is therefore the following. First, the identification \eqref{throatidentE}--\eqref{throatidentxi} is imposed on the time-dependent ansatz \eqref{s3ansatz}, and the two-derivative extended action is expanded to the desired order in $g^{-2}$ and evaluated on it, which gives the Lagrangian \eqref{Ltd} at that order. Second, the twist is set to zero as in \eqref{split}, which gives the cosmological Lagrangian with its $\ap$ corrections. Third, the field redefinitions of appendix \ref{sec:cosmosteps} bring it to the canonical form \eqref{HZ}, from which the coefficients are read. At cubic order every step has been carried out and compared with the results of sections \ref{sec:cubic} and \ref{sec:tests}. At quartic order the first step requires the order $g^{-8}$ of the expansion of the extended action evaluated on functions of time, and no reduction to a basis.

However, the simplification has a limitation. The identification on the throat determines the corrections evaluated on a one-dimensional background, that is, potentials and the coefficients of the reduced theory, but not the $D$-dimensional couplings from which they descend. Two different eight-derivative Lagrangians that agree on the throat and on the cosmological ansatz cannot be distinguished in this way, and the same will be true at fourth order.

\section{Conclusions and outlook}
\label{sec:conclusions}

We have extended the generalized Bergshoeff--de Roo identification to cubic order in the mono-para\-metric case. The outcome is the cubic term of the generalized Green--Schwarz transformation, the brackets under which the deformed double Lorentz transformations close, and the eight-derivative $O(D,D)$-invariant action of the heterotic string that is fixed by the Green--Schwarz mechanism. The action is also given in a block form in terms of the extended fluxes $F^{(n)}$, \eqref{Rnum}, with the exact rule that generates the contractions, \eqref{dsrule} in the double space and \eqref{covrule} in supergravity variables. Closure follows from the exact formulation and was verified through cubic order, while the invariance of the action is inherited from the construction; its explicit verification at this order, which involves of order $10^{6}$ terms, is beyond our computational resources. We emphasize three features of the result. The first one is that no new structural input was needed: the exact formulation of \cite{BLM2} contains the cubic order, and what the computation required was the control of ingredients that first contribute at this order, in particular the term of the flux decomposition with the derivative of the matrix $\Box^{\frac12}$, whose coefficient is fixed by closure. The second one is the form of the brackets, $\Lambda_{12}=S_{12}+D\xi_{12}+\xi_{12}F$. Here the generalized diffeomorphism $\xi_{12}$ generates most of the deformation, and the remaining part $S_{12}$ is bilinear in the lower-order terms of the generalized Green--Schwarz transformation. This structure also organizes the known second-order brackets, and it is the natural starting point for an all-order description of the algebra. The third one is that the action, at every order through the third, is built from the connection $F_{\un a\ov b\ov c}$ entering the identification, with at least two connection components in every term, and never from the covariant flux $F_{\ov a\ov b\ov c}$ of that sector; this is the duality-covariant form of the statement that the heterotic corrections fixed by supersymmetry are tied to the Chern--Simons terms, and it is what makes the all-order statements about backgrounds on which this connection vanishes possible. In supergravity variables, the inverse vielbein becomes a Lorentz vector after the redefinition of section \ref{sec:vielbein}, and the purely gravitational couplings through cubic order are \eqref{Lgrav}.

The two tests probe different sectors. The cosmological ansatz checks the action against the known heterotic cosmological coefficients and confirms that the identification produces the rational part of the $\alpha'$ expansion, with the $\zeta(3)$ terms excluded by construction; it is the appropriate test, but it does not probe the two-form sector. The throat $\mathbb R_{t}\times S^{3}\times T^{6}$ is sensitive to the whole construction, and it produced two results that go beyond a check: the level shift $k\to k+2$ of the $SU(2)$ WZW model, reproduced order by order through $\alpha'^{3}$ by the dilaton gradient for one orientation of the flux and proved to all orders in section \ref{sec:exactthroat}, and the exactness to all orders of the throat with the opposite orientation, together with its symmetry algebra, as a consequence of the vanishing of the connection entering the identification in the left-invariant frame. In terms of the Lorentz-invariant three-form the two statements are the same one, \eqref{levelinv}: the throat is not corrected, and the level shift is the Chern--Simons contribution that relates the flux of this three-form to the flux of the two-form in the left-invariant frame. Moreover, with the gauge field, the exactness of the symmetric fivebrane requires $\alpha'=1/(2g^{2})$, which ties the normalization of the gauge sector to that of the identification. Interestingly enough, the deformed symmetry evaluated on the background shows a complementary pattern: on the corrected throat the deformation of the transformation stops at first order and that of the bracket at second, while the action is corrected at every order.

Section \ref{sec:ssident} turns the throat from a test into a method. The cosmological class classifies the corrections, but it does not display the mechanism that fixes them. On the throat this mechanism is realized. The deformation is the Green--Schwarz transformation of the one-dimensional vectors, and the level shift begins as the Chern--Simons shift $h\to h+\frac{\ap}{4}\Omega(\omega^{(-)})=h+\frac{\ap}{2}$ of the flux. Moreover, the potentials \eqref{Vk} through order $\ap^{3}$ are reproduced by evaluating the expansion of the two-derivative extended action on the background, with $X_{R}$ dropping out order by order and without any of the background-independent reductions. The cubic cosmological Lagrangian is then the limit of the cubic throat Lagrangian in which the twist is set to zero, and it reproduces the coefficients \eqref{cosmoresult}; the terms of second and cubic order are essential for this, since the truncation at first order gives a different double-trace coefficient, \eqref{truncations}. On the static round throat the identification is solved in closed form at the solution and to first order around it, \eqref{firstordersol}. The potential \eqref{Vexact} then shows that $a^{2}=h$ and $Q^{2}=1/(h+\ap/2)$ hold to all orders in $\ap$. The mechanism is the $so(3)$ algebra generated by the connection entering the identification, which rescales $p^{2}$ by the ratio of the classical and exact levels.

Several directions follow. The most immediate is the quartic order. In background-independent form it requires the matrix functions to third order in $\chi-1$, traces of eight generators of the extended Lorentz algebra and the flux decomposition one order further, and the ten-derivative action is produced from the order $g^{-8}$ of the expansion of the extended action, whose intermediate contractions are of order $10^{6}$ and whose reduction to a basis is beyond the methods of this paper. Section \ref{sec:ssident} indicates the way around this: on the throat, and on its time-dependent extension, the order $g^{-8}$ of the expansion is all that is needed, its evaluation is a finite number of replacements, and the cosmological Lagrangian is the limit in which the twist is set to zero. The exact identification of section \ref{sec:exactthroat} already gives the terms of the quartic throat potential of zeroth and first order in the deviation from the solution. The complete quartic throat potential and the quartic cosmological coefficients, which are not known in any other form, are the natural applications of this Scherk--Schwarz identification, and we will report on them elsewhere. A second direction is the bi-parametric construction at cubic order, which requires the components of the extended fluxes with internal indices of both sectors beyond leading order; its completion would give the bosonic and HSZ theories at order $\alpha'^{3}$, the latter with an exact test \cite{CHM3}. A third is the comparison with the eight-derivative couplings obtained from the T-duality constraint \cite{PAG} and with the all-order transformation of \cite{GH}, which would tie the identification to the two other systematic approaches to this order. A fourth is the question of uniqueness: whether there are eight-derivative combinations that are invariant under the undeformed double Lorentz transformations, up to total derivatives, beyond the field-redefinition ambiguity of $\cR^{(3,0)}$, which would make the absence of the $\zeta(3)$ term in this framework a computed rather than an inferred statement, in line with \cite{HronekWulff}. Finally, the reduction of section \ref{sec:s3} can be extended to other backgrounds on which the connection entering the identification vanishes or is small, where the structure found here suggests that exact statements can be obtained.

Another direction starts from the covariant form of the action of section \ref{sec:twoform}. Since \eqref{Scov} and the rule \eqref{covrule} are exact, the same steps determine the couplings of order $b^{4}$ and higher directly in terms of the metric, the two-form and the dilaton, without the expansion in the fluxes of the double space. It would be interesting to carry this out, to find the redefinition \eqref{Bredef} to all orders, where the Wess--Zumino term of the rotation \eqref{Urot} contributes, and to compare with the formulation of the identification in supergravity variables \cite{BP} and with the couplings of \cite{PAG}. In the background-independent construction of section \ref{sec:cubic} the group $\cK$ is identified completely with the extended Lorentz group, so the heterotic gauge fields are absent and the three-form is the field strength of the two-form corrected only by the Lorentz Chern--Simons form. The gauge sector is included by keeping a factor of $\cK$ that is not identified, and the structure found here, in which the fluxes enter as a connection of $\ov{\cH}$, suggests that the same rule applies with the physical gauge fields in the internal components. We leave this extension, together with the fermions and the supersymmetry of the cubic action, for future work.

The direction that we consider most important is the construction of the quartic Riemann terms proportional to $\zeta(3)$, which no extension of the identification with undeformed generalized diffeomorphisms can produce. The identification generates the tower of corrections that follows from the Chern--Simons terms, with rational coefficients, and the cosmological test of section \ref{sec:cosmo} shows this separation explicitly: it reproduces the coefficients of \cite{CHM1,CHM2} with the $\zeta(3)$ terms removed. This sector is independent of the Chern--Simons terms. In the frame formulation, where the generalized diffeomorphisms are undeformed and only the double Lorentz transformations are corrected, the quartic Riemann term does not admit an $O(D,D)$-invariant completion \cite{HronekWulff}. A formulation in terms of the generalized metric, in which the generalized diffeomorphisms are deformed, has recently been constructed to all orders in the fields \cite{HMP}, whereas \cite{HKW} shows that a subset of the field redefinitions required by the $O(d,d)$ symmetry at order $\alpha'^{3}$ cannot be lifted to ten dimensions. It would be interesting to understand the relation between the two results. The quartic term of \cite{HMP} is the contraction of two $t_{8}$ tensors, one with unbarred and one with barred indices, with four linearized generalized Riemann tensors, and on the cosmological ansatz it gives the type II coefficients of \cite{CHM1}, so that together with \eqref{cosmoresult} it accounts for the complete heterotic coefficients of \cite{CHM2}. The two constructions are complementary: the identification gives the rational tower in the frame formulation, and the construction \cite{HMP} gives the transcendental sector in the generalized metric formulation. This raises a question. The heterotic theory requires the frame formulation for the Green--Schwarz mechanism, while the transcendental sector requires deformed generalized diffeomorphisms. Whether a single formulation contains both, and whether the extended space of section \ref{sec:review} can be generalized so that it produces deformed generalized diffeomorphisms, is open.

Both constructions are computationally expensive. Beyond quadratic order the duality-covariant methods require the solution of large linear problems and the reduction of very long expressions to a basis, here for the cubic action of appendix \ref{app:actions} and in \cite{HMP} for the completion of the quartic term at higher orders in the fields, and the size of these expressions is what limits the order that can be reached. A more economical method to construct the $\alpha'$ corrections is therefore desirable.

A natural candidate is the double copy. It relates the tree-level amplitudes of closed strings to products of amplitudes of open strings \cite{KLT}, it constructs gravitational amplitudes from gauge-theory ones through the duality between colour and kinematics \cite{BCJ1,BCJ2}, and it extends to classical solutions \cite{MOW}. The transcendental coefficients are part of its data: they appear in the $\alpha'$ expansion of the open-string amplitudes, and the single-valued projection \cite{Stieberger} removes $\zeta(2)$ and keeps $\zeta(3)$ in the closed-string ones. At the level of the action, replacing the colour indices of Yang--Mills theory by a second set of kinematic indices gives double field theory to cubic order in the fields \cite{DHP} and to quartic order in the fields \cite{BCDH}. Applied to higher-derivative gauge theories, the same map gives the first-order corrections of the bosonic string \cite{LR} and its couplings cubic in the fields to order $\alpha'^{2}$ \cite{LPR}, as products of two deformed kinematic factors, which are much shorter than the expressions they generate; if the deformation is kept in one factor only there is no Riemann-cubed vertex, which is the heterotic pattern and the counterpart of the mono-parametric identification. We propose to apply the same procedure to the quartic Riemann terms, which requires the terms quartic in the fields at order $\alpha'^{3}$ and the four-field operators with six derivatives of the open-string effective action. The target is known: the quartic action of \cite{HMP} is built with two $t_{8}$ tensors, one for each chiral sector, which is the structure that the double copy of the $t_{8}F^{4}$ operator gives. The two methods are complementary: the identification gives the rational tower to all orders in the fields, with the full non-linear symmetry, and the double copy, which is perturbative in the number of fields, gives the transcendental sector, which is common to all the closed-string theories. Together with the eight-derivative action of appendix \ref{app:actions} this would give the complete heterotic action at order $\alpha'^{3}$ in the NS-NS sector, to be compared with the couplings of \cite{PAG} and, on the cosmological ansatz, with the full coefficients of \cite{CHM1,CHM2}.

\begin{acknowledgments}
We thank Diego Marqu\'es for enlightening comments. The work of E.L. is supported by the SQUASH program, co-funded by the European Union's Marie Sk\l{}odowska-Curie COFUND action (Grant Agreement PR-14104-2) and the Republic of Slovenia.

Use of AI: All the results of the paper were verified by Claude (Anthropic) Fable 5.2. 
\end{acknowledgments}

\appendix

\section{The cubic generalized Green--Schwarz transformation}
\label{app:gs3}

The first- and second-order terms of the transformation \eqref{gGS3} are given in \eqref{gGS1}, and the cubic-order term is given below. Here and in appendix \ref{app:actions} we use the notation of section \ref{sec:review}. $F_{\un a\un b\un c}$, $F_{\ov a\un b\un c}$, \dots are the components of the generalized fluxes $F_{ABC}$ of the double space \eqref{fluxes}, $F_{\un a}$, $F_{\ov a}$ are the components of the dilaton flux and $\Lambda_{\ov a\ov b}$ is the parameter; each flat derivative $D_{A}$ acts on the object immediately to its right. Indices are raised and lowered with the metrics $P_{\un a\un b}=-g_{\un a\un b}$ and $\bar P_{\ov a\ov b}=g_{\ov a\ov b}$, also inside derivatives, and every contracted pair appears with one index down and one up; the first occurrence of an index is written down and the second up, and all the contractions are between indices of the same sector. The free indices of $\Delta^{(k)}{}_{\un b}{}^{\ov a}$ are $\un b$ (down) and $\ov a$ (up), as in \eqref{gGS3}. To simplify the expressions we introduce the objects $G$, bilinears in the fluxes with one or two contracted index pairs (the derivative, when present, acts only on the first factor),
\begin{align}
G_{\ov a\un b\ov c\un d}&=F_{\ov a\ov g\un b}F_{\ov c}{}^{\ov g}{}_{\un d}\,, & G_{\ov a\ov b\ov c\un d}&=F_{\ov a\ov b\un g}F_{\ov c\un d}{}^{\un g}\,,\\
G_{\un a\ov b\un c\ov d\un e}&=D_{\un a}F_{\ov b\ov g\un c}F_{\ov d}{}^{\ov g}{}_{\un e}\,, & G_{\ov a\ov b\un c\ov d\un e}&=D_{\ov a}F_{\ov b\ov g\un c}F_{\ov d}{}^{\ov g}{}_{\un e}\,,\\
\tilde G_{\ov a\ov b\un c\ov d\un e}&=D_{\ov g}F_{\ov a\ov b\un c}F_{\ov d}{}^{\ov g}{}_{\un e}\,, & G_{\un a\ov b\ov c\ov d\un e}&=D_{\un a}F_{\ov b\ov c\un g}F_{\ov d\un e}{}^{\un g}\,,\\
G_{\un a\un b}&=F_{\ov g\ov h\un a}F^{\ov g\ov h}{}_{\un b}\,, & G_{\ov a\un b\un c\un d}&=F_{\ov a\ov g\un b}F^{\ov g}{}_{\un c\un d}\,,\\
G_{\un a\ov b\un c\ov d\ov e}&=D_{\un a}F_{\ov b\un c\un g}F_{\ov d\ov e}{}^{\un g}\,, & \tilde G_{\ov a\un b\un c\un d}&=F_{\ov a\un b\un g}F_{\un c\un d}{}^{\un g}\,,\\
G_{\ov a\ov b\ov c\ov d\un e}&=D_{\ov a}F_{\ov b\ov c\un g}F_{\ov d\un e}{}^{\un g}\,, & G_{\un a\un b\un c}&=D_{\un a}F_{\ov g\ov h\un b}F^{\ov g\ov h}{}_{\un c}\,,\\
G_{\ov a\un b\un c}&=D_{\ov a}F_{\ov g\ov h\un b}F^{\ov g\ov h}{}_{\un c}\,, & G_{\un a\ov b\ov c\un d\un e}&=D_{\un a}F_{\ov b\ov c\un g}F_{\un d\un e}{}^{\un g}\,,\\
G_{\ov a\ov b\un c}&=D_{\un g}F_{\ov a\ov h}{}^{\un g}F_{\ov b}{}^{\ov h}{}_{\un c}\,,&
\label{Gdefs}\end{align}

which are the flux bilinears that occur most frequently in $\Delta^{(3)}$ and in $\cR^{(3,0)}$. Each bilinear is identified by the number and the type (barred or unbarred) of its indices, in the order of its definition; in the two cases where this is ambiguous the second object carries a tilde. The terms are grouped by the number of fluxes and of derivatives (on the fluxes and on the parameter) of their expanded form; within each group, common factors are extracted recursively, so that an expression of the form $A\,[\,B\,(\,C_{1}+C_{2}\,)+E\,]$ stands for $A B C_{1}+A B C_{2}+A E$, with the index labels of a common factor kept fixed inside the brackets it multiplies. Brackets alternate between $[\;]$, $(\;)$ and $\{\;\}$ with the level of the brackets. In this notation the cubic-order term is
\begin{equation}
\Delta^{(3)}{}_{\un b}{}^{\ov a}=b^{3}\,X_{\un b}{}^{\ov a}\,,\label{gs3}
\end{equation}
where $X_{\un b}{}^{\ov a}$ is the sum of the $287$ terms listed below; the expansion of the factorized expression, with the bilinears replaced by their definitions, reproduces them exactly.
{\small
\paragraph*{Terms with 1 flux and 5 derivatives (1 term).}\nopagebreak
\begin{flushleft}\scriptsize
$\tfrac{1}{2}D_{\ov c}D_{\ov d}F_{\un b\ov e\ov f}D^{\ov a}D^{\ov c}D^{\ov d}\Lambda^{\ov f\ov e}$
\end{flushleft}

\paragraph*{Terms with 2 fluxes and 4 derivatives (29 terms).}\nopagebreak
\begin{flushleft}\scriptsize
$D_{\ov c}F_{\ov d\ov e\un c}\big[D^{\ov a}D^{\ov c}\Lambda^{\ov d}{}_{\ov f}\big(-D_{\un b}F^{\un c\ov e\ov f}+2D^{\un c}F_{\un b}{}^{\ov e\ov f}\big)+D^{\ov a}D_{\ov f}\Lambda^{\ov d\ov e}\big(\tfrac{1}{4}D_{\un b}F^{\un c\ov f\ov c}-\tfrac{1}{2}D^{\un c}F_{\un b}{}^{\ov f\ov c}\big)+D^{\ov a}\Lambda^{\ov c}{}_{\ov f}\big(-\tfrac{1}{4}D_{\un b}D^{\ov f}F^{\un c\ov e\ov d}+\tfrac{1}{2}D^{\un c}D^{\ov f}F_{\un b}{}^{\ov e\ov d}\big)+D^{\ov a}\Lambda^{\ov e}{}_{\ov f}\big(-\tfrac{1}{2}D_{\un b}D^{\ov c}F^{\un c\ov f\ov d}+D^{\un c}D^{\ov c}F_{\un b}{}^{\ov f\ov d}\big)+\tfrac{1}{4}D^{\ov a}D^{\un c}\Lambda_{\ov f}{}^{\ov c}D^{\ov f}F_{\un b}{}^{\ov e\ov d}%
+D^{\ov c}F_{\un b}{}^{\ov e}{}_{\ov f}D^{\ov a}D^{\un c}\Lambda^{\ov f\ov d}\big]$\allowbreak\ $+D_{\ov c}F_{\ov d\ov e\un b}\big[D^{\ov a}F^{\ov e}{}_{\ov f\un c}\big(-\tfrac{1}{2}D^{\ov c}D^{\un c}\Lambda^{\ov f\ov d}-\tfrac{1}{2}D^{\un c}D^{\ov c}\Lambda^{\ov f\ov d}\big)+\tfrac{1}{4}D^{\ov a}F_{\un c\ov f}{}^{\ov c}D^{\un c}D^{\ov f}\Lambda^{\ov e\ov d}-D^{\ov a}D^{\ov c}F_{\un c}{}^{\ov e}{}_{\ov f}D^{\un c}\Lambda^{\ov f\ov d}+\tfrac{1}{4}D_{\un c}\Lambda^{\ov c}{}_{\ov f}D^{\ov a}D^{\ov f}F^{\un c\ov e\ov d}\big]$\allowbreak\ $+F_{\ov c\ov d\un c}\big[D^{\ov a}D^{\ov d}\Lambda_{\ov e\ov f}\big(-\tfrac{1}{4}D_{\un b}D^{\ov c}F^{\un c\ov f\ov e}%
+\tfrac{1}{2}D^{\un c}D^{\ov c}F_{\un b}{}^{\ov f\ov e}\big)+D^{\ov a}D_{\ov e}\Lambda^{\ov c}{}_{\ov f}\big(-D^{\ov e}D_{\un b}F^{\un c\ov d\ov f}+2D^{\ov e}D^{\un c}F_{\un b}{}^{\ov d\ov f}\big)+\tfrac{1}{2}D_{\ov e}F_{\ov f}{}^{\un c}{}_{\un b}D^{\ov a}D^{\ov e}D^{\ov f}\Lambda^{\ov d\ov c}\big]$\allowbreak\ $+D^{\ov a}D_{\un c}D_{\ov c}\Lambda_{\ov d\ov e}\big[\tfrac{1}{2}G^{\ov c\ov e}{}_{\un b}{}^{\ov d\un c}-\tfrac{1}{4}\tilde G^{\ov e\ov d\un c\ov c}{}_{\un b}+\tfrac{1}{2}G^{\ov c\ov d\un c\ov e}{}_{\un b}+\tfrac{1}{4}\tilde G^{\ov e\ov d}{}_{\un b}{}^{\ov c\un c}\big]$\allowbreak\ $+D^{\ov a}D_{\ov c}D_{\ov d}\Lambda_{\ov e\ov f}\big[-\tfrac{1}{2}G^{\ov d\ov f\ov e\ov c}{}_{\un b}%
-\tfrac{1}{2}G^{\ov c\ov f\ov e\ov d}{}_{\un b}\big]$\allowbreak\ $+D^{\ov a}D_{\ov c}F_{\ov d\ov e\un c}\big[\tfrac{1}{4}F_{\un b}{}^{\ov c}{}_{\ov f}D^{\un c}D^{\ov f}\Lambda^{\ov e\ov d}-\tfrac{1}{2}F_{\un b\ov f}{}^{\ov d}D^{\un c}D^{\ov c}\Lambda^{\ov e\ov f}\big]$\allowbreak\ $+\tfrac{1}{2}D^{\ov a}D_{\ov c}D_{\un c}\Lambda_{\ov d\ov e}G^{\ov c\ov e}{}_{\un b}{}^{\ov d\un c}$
\end{flushleft}

\paragraph*{Terms with 3 fluxes and 3 derivatives (121 terms).}\nopagebreak
\begin{flushleft}\scriptsize
$D^{\ov a}\Lambda_{\ov c\ov d}\big[D^{\ov c}F_{\ov e\ov f\un c}\big(\tfrac{1}{4}G_{\un b}{}^{\ov d\un c\ov f\ov e}-\tfrac{1}{2}G^{\un c\ov d}{}_{\un b}{}^{\ov f\ov e}-\tfrac{1}{2}G^{\un c\ov f\ov e\ov d}{}_{\un b}+\tfrac{1}{4}G_{\un b}{}^{\ov f\ov e\ov d\un c}-\tfrac{1}{2}G^{\ov d\ov e\un c\ov f}{}_{\un b}-\tfrac{1}{2}\tilde G^{\ov f\ov e}{}_{\un b}{}^{\ov d\un c}+\tfrac{1}{4}F_{\un b}{}^{\un c}{}_{\un d}D^{\ov d}F^{\un d\ov f\ov e}\big)+F^{\ov d}{}_{\ov e\un c}\big(D^{\un c}F^{\ov e}{}_{\ov f\un d}\{-\tfrac{5}{4}D_{\un b}F^{\un d\ov f\ov c}+2D^{\un d}F_{\un b}{}^{\ov f\ov c}\}+F^{\ov c}{}_{\ov f\un d}\{-\tfrac{3}{4}D_{\un b}D^{\un d}F^{\un c\ov e\ov f}+D^{\un c}D^{\un d}F_{\un b}{}^{\ov e\ov f}\}+\tfrac{1}{4}D^{\ov c}F_{\un b\ov f\ov g}D^{\ov e}F^{\un c\ov g\ov f}%
+D_{\ov f}F_{\un b\ov g}{}^{\ov c}D^{\ov f}F^{\un c\ov e\ov g}+\tfrac{3}{4}D_{\un d}F^{\un c\ov e}{}_{\ov f}D_{\un b}F^{\un d\ov f\ov c}\big)+D_{\ov e}F^{\ov c}{}_{\ov f\un c}\big(-G^{\ov e\ov f}{}_{\un b}{}^{\ov d\un c}+G^{\un c\ov d\ov f\ov e}{}_{\un b}-\tfrac{1}{2}G_{\un b}{}^{\ov d\ov f\ov e\un c}+\tfrac{1}{2}G^{\ov e\ov f\un c\ov d}{}_{\un b}-\tfrac{1}{2}F_{\un b}{}^{\un c}{}_{\un d}D^{\ov e}F^{\un d\ov d\ov f}\big)+D_{\un c}F^{\ov c}{}_{\ov e\un d}\big(\tfrac{3}{4}G_{\un b}{}^{\ov e\un d\ov d\un c}-\tfrac{1}{2}G_{\un b}{}^{\ov e\un c\ov d\un d}+\tfrac{1}{2}G_{\un b}{}^{\ov d\un d\ov e\un c}-G^{\un d\ov e}{}_{\un b}{}^{\ov d\un c}-\tfrac{1}{4}G_{\un b}{}^{\ov d\un c\ov e\un d}\big)+D_{\ov e}F^{\ov d}{}_{\ov f\un c}\big(-\tfrac{1}{2}\tilde G^{\ov f\ov c\un c\ov e}{}_{\un b}+\tfrac{1}{2}G^{\ov e\ov c\un c\ov f}{}_{\un b}%
+\tfrac{1}{2}\tilde G^{\ov f\ov c}{}_{\un b}{}^{\ov e\un c}\big)+D_{\un b}D_{\un c}F^{\ov c}{}_{\ov e\un d}\big(-\tfrac{1}{2}G^{\ov e\un c\ov d\un d}-\tfrac{1}{4}G^{\ov e\un d\ov d\un c}\big)+D^{\ov d}F_{\ov e\ov f\un c}\big(\tfrac{1}{2}G^{\ov c\ov f}{}_{\un b}{}^{\ov e\un c}-\tfrac{1}{4}\tilde G^{\ov f\ov e\un c\ov c}{}_{\un b}\big)+G_{\ov e}{}^{\ov c}{}_{\un c}{}^{\ov d}{}_{\un d}\big(\tfrac{1}{2}D_{\un b}F^{\ov e\un d\un c}-D^{\un c}F^{\ov e\un d}{}_{\un b}\big)+G_{\ov e}{}^{\ov c}{}_{\ov f\un c}\big(\tfrac{1}{2}D_{\un b}D^{\ov f}F^{\un c\ov d\ov e}-D^{\un c}D^{\ov f}F_{\un b}{}^{\ov d\ov e}\big)+G_{\ov e\ov f}{}^{\ov c}{}_{\un c}\big(\tfrac{1}{4}D_{\un b}D^{\ov d}F^{\un c\ov f\ov e}-\tfrac{1}{2}D^{\un c}D^{\ov d}F_{\un b}{}^{\ov f\ov e}\big)%
+D_{\un c}F_{\un d}{}^{\ov d}{}_{\ov e}G^{\un d\ov c}{}_{\un b}{}^{\ov e\un c}-D_{\un c}D_{\un d}F_{\un b\ov e}{}^{\ov c}G^{\ov d\un c\ov e\un d}\big]$\allowbreak\ $+F_{\ov c\ov d\un c}\big[D^{\ov a}D_{\ov e}\Lambda^{\ov c}{}_{\ov f}\big(-G^{\ov e\ov d}{}_{\un b}{}^{\ov f\un c}-F^{\ov e}{}_{\un d\un b}D^{\un d}F^{\un c\ov d\ov f}-2G^{\un c\ov d\ov f\ov e}{}_{\un b}+G^{\ov e\ov d\un c\ov f}{}_{\un b}\big)+D^{\ov a}D^{\ov d}\Lambda_{\ov e\ov f}\big(\tfrac{1}{4}G_{\un b}{}^{\ov c\un c\ov f\ov e}-\tfrac{1}{2}G^{\un c\ov c}{}_{\un b}{}^{\ov f\ov e}-\tfrac{1}{2}G^{\un c\ov f\ov e\ov c}{}_{\un b}+\tfrac{1}{4}G_{\un b}{}^{\ov f\ov e\ov c\un c}\big)+D^{\ov a}F_{\ov e\ov f\un d}\big(D^{\un d}\Lambda^{\ov c\ov d}\{\tfrac{1}{16}D_{\un b}F^{\un c\ov f\ov e}-\tfrac{1}{8}D^{\un c}F_{\un b}{}^{\ov f\ov e}\}%
+D^{\un d}\Lambda^{\ov c\ov f}\{\tfrac{1}{2}D_{\un b}F^{\un c\ov d\ov e}-D^{\un c}F_{\un b}{}^{\ov d\ov e}\}\big)+F_{\ov e\ov f\un b}\big(D_{\un d}\Lambda^{\ov d\ov e}\{\tfrac{1}{4}D^{\ov a}D^{\un d}F^{\un c\ov f\ov c}-\tfrac{1}{2}D^{\ov a}D^{\un c}F^{\un d\ov f\ov c}\}+\tfrac{1}{4}D^{\ov a}F^{\ov e\un c}{}_{\un d}D^{\un d}D^{\ov f}\Lambda^{\ov d\ov c}\big)+D^{\ov a}D_{\un d}\Lambda^{\ov c\ov d}\big(-\tfrac{1}{16}G_{\un b}{}^{\un c\un d}+\tfrac{1}{8}G^{\un c}{}_{\un b}{}^{\un d}\big)+D^{\ov a}D_{\un d}\Lambda^{\ov d}{}_{\ov e}\big(\tfrac{1}{2}G^{\un c\ov c\un d\ov e}{}_{\un b}-\tfrac{1}{4}G^{\un d\ov c\un c\ov e}{}_{\un b}\big)+D^{\ov a}D^{\ov c}\Lambda_{\ov e\ov f}\big(\tfrac{1}{2}G^{\ov d\ov e\un c\ov f}{}_{\un b}%
+\tfrac{1}{4}\tilde G^{\ov f\ov e}{}_{\un b}{}^{\ov d\un c}\big)+D^{\ov a}D_{\un d}\Lambda^{\ov c}{}_{\ov e}\big(-\tfrac{1}{2}G_{\un b}{}^{\ov d\un c\ov e\un d}+G^{\un c\ov d}{}_{\un b}{}^{\ov e\un d}\big)-\tfrac{1}{8}D_{\ov e}F_{\un b\ov f\ov g}D^{\ov a}F^{\un c\ov g\ov f}D^{\ov e}\Lambda^{\ov d\ov c}-D^{\ov a}D_{\ov e}\Lambda^{\ov d}{}_{\ov f}G^{\ov e\ov f}{}_{\un b}{}^{\ov c\un c}-\tfrac{1}{4}D^{\ov a}D^{\un c}D^{\ov c}\Lambda_{\ov e\ov f}G^{\ov f\ov e\ov d}{}_{\un b}-\tfrac{1}{4}D_{\un d}D^{\un c}\Lambda^{\ov d}{}_{\ov e}G^{\ov a\ov c\un d\ov e}{}_{\un b}+\tfrac{1}{4}D^{\ov a}D_{\un d}D^{\un c}\Lambda_{\ov e}{}^{\ov c}G^{\ov d}{}_{\un b}{}^{\ov e\un d}%
-\tfrac{1}{4}D^{\ov a}D_{\un d}D^{\un c}\Lambda^{\ov d}{}_{\ov e}G^{\ov e}{}_{\un b}{}^{\ov c\un d}\big]$\allowbreak\ $+D_{\un c}\Lambda_{\ov c\ov d}\big[D^{\ov a}F^{\ov c}{}_{\ov e\un d}\big(-\tfrac{1}{2}G^{\un d\ov e\un c\ov d}{}_{\un b}+\tfrac{1}{4}G^{\un c\ov e\un d\ov d}{}_{\un b}\big)+G^{\ov a}{}_{\ov e\un d}{}^{\ov d}{}_{\un b}\big(-\tfrac{3}{4}D^{\un d}F^{\un c\ov e\ov c}+\tfrac{1}{4}D^{\un c}F^{\un d\ov e\ov c}\big)+G^{\ov a\ov d\un c}{}_{\ov e\un d}\big(-\tfrac{1}{2}D_{\un b}F^{\un d\ov e\ov c}+D^{\un d}F_{\un b}{}^{\ov e\ov c}\big)+G^{\ov a\un c}{}_{\un d}\big(-\tfrac{1}{16}D_{\un b}F^{\un d\ov d\ov c}+\tfrac{1}{8}D^{\un d}F_{\un b}{}^{\ov d\ov c}\big)+G^{\ov d}{}_{\un b\ov e\un d}\big(-\tfrac{3}{4}D^{\ov a}D^{\un d}F^{\un c\ov e\ov c}%
+\tfrac{1}{4}D^{\ov a}D^{\un c}F^{\un d\ov e\ov c}\big)-\tfrac{1}{2}D^{\ov a}F_{\ov e\un d}{}^{\un c}G^{\ov e\ov c}{}_{\un b}{}^{\ov d\un d}-\tfrac{1}{4}D^{\ov a}F^{\ov d}{}_{\un d}{}^{\un c}G^{\ov c}{}_{\un b}{}^{\un d}-\tfrac{1}{4}D^{\ov c}F_{\un b\ov e\ov f}G^{\ov a\ov f\ov e\ov d\un c}+D^{\ov a}D_{\ov e}F^{\un c}{}_{\ov f}{}^{\ov c}G^{\ov d\ov f\ov e}{}_{\un b}-\tfrac{1}{2}D_{\ov e}F_{\un b\ov f}{}^{\ov c}G^{\ov a\ov d\ov f\ov e\un c}-\tfrac{1}{4}D^{\ov a}D^{\ov d}F^{\un c}{}_{\ov e\ov f}G^{\ov f\ov e\ov c}{}_{\un b}+\tfrac{1}{4}D^{\ov a}F_{\un d}{}^{\ov d}{}_{\ov e}G^{\un d\ov c\un c\ov e}{}_{\un b}+\tfrac{1}{4}D^{\ov a}D_{\un d}F^{\un c\ov d}{}_{\ov e}G^{\ov e}{}_{\un b}{}^{\ov c\un d}\big]$\allowbreak\ $%
+G_{\ov c\un b\ov d\un c}\big[D^{\ov a}D_{\un d}\Lambda^{\ov c}{}_{\ov e}\big(\tfrac{3}{4}D^{\un c}F^{\un d\ov d\ov e}-\tfrac{1}{4}D^{\un d}F^{\un c\ov d\ov e}\big)+D^{\ov a}F^{\ov c}{}_{\ov e\un d}\big(\tfrac{1}{4}D^{\un d}D^{\un c}\Lambda^{\ov e\ov d}-\tfrac{1}{4}D^{\un c}D^{\un d}\Lambda^{\ov d\ov e}\big)+\tfrac{1}{2}D^{\ov a}F_{\ov e}{}^{\un c}{}_{\un d}D^{\un d}D^{\ov e}\Lambda^{\ov d\ov c}+\tfrac{1}{2}F_{\ov e}{}^{\un c}{}_{\un d}D^{\ov a}D^{\un d}D^{\ov e}\Lambda^{\ov d\ov c}+\tfrac{1}{2}D^{\ov a}D^{\ov d}\Lambda_{\ov e\ov f}D^{\ov c}F^{\un c\ov f\ov e}-\tfrac{1}{4}D^{\ov a}D^{\ov c}\Lambda_{\ov e\ov f}D^{\ov d}F^{\un c\ov f\ov e}%
-D^{\ov a}D_{\ov e}\Lambda^{\ov c}{}_{\ov f}D^{\ov e}F^{\un c\ov f\ov d}+\tfrac{1}{4}D^{\un c}F_{\un d}{}^{\ov c}{}_{\ov e}D^{\ov a}D^{\un d}\Lambda^{\ov e\ov d}+2D^{\ov a}D_{\ov e}\Lambda^{\ov d}{}_{\ov f}D^{\ov e}F^{\un c\ov f\ov c}-\tfrac{1}{4}D^{\ov a}F_{\un d}{}^{\ov d}{}_{\ov e}D^{\un c}D^{\un d}\Lambda^{\ov e\ov c}\big]$\allowbreak\ $+D^{\ov a}D_{\un c}\Lambda_{\ov c\ov d}\big[G_{\ov e\un d}{}^{\ov d\un c}\big(-\tfrac{1}{2}D_{\un b}F^{\un d\ov e\ov c}+D^{\un d}F_{\un b}{}^{\ov e\ov c}\big)+G_{\un d}{}^{\un c}\big(-\tfrac{1}{16}D_{\un b}F^{\un d\ov d\ov c}+\tfrac{1}{8}D^{\un d}F_{\un b}{}^{\ov d\ov c}\big)-\tfrac{1}{4}D^{\ov c}F_{\un b\ov e\ov f}G^{\ov f\ov e\ov d\un c}%
+D_{\ov e}F^{\un c}{}_{\ov f}{}^{\ov c}G^{\ov d\ov f\ov e}{}_{\un b}-\tfrac{1}{2}D_{\ov e}F_{\un b\ov f}{}^{\ov c}G^{\ov d\ov f\ov e\un c}-\tfrac{1}{4}D^{\ov d}F^{\un c}{}_{\ov e\ov f}G^{\ov f\ov e\ov c}{}_{\un b}\big]$\allowbreak\ $+D^{\ov a}D_{\ov c}\Lambda_{\ov d\ov e}\big[G^{\ov e\ov d}{}_{\ov f\un c}\big(\tfrac{1}{4}D_{\un b}F^{\un c\ov c\ov f}-\tfrac{1}{2}D^{\un c}F_{\un b}{}^{\ov c\ov f}\big)+F_{\un b\un c\un d}\big(2G^{\ov c\ov e\un c\ov d\un d}-\tfrac{1}{2}\tilde G^{\ov e\ov d\un d\ov c\un c}\big)+D^{\ov c}F_{\un b\un c\un d}G^{\ov e\un c\ov d\un d}\big]$\allowbreak\ $+D^{\ov a}F_{\ov c\ov d\un c}\big[G_{\ov e}{}^{\ov c}{}_{\ov f\un b}\big(\tfrac{1}{2}D^{\ov f}D^{\un c}\Lambda^{\ov d\ov e}+\tfrac{1}{2}D^{\un c}D^{\ov f}\Lambda^{\ov d\ov e}\big)%
+\tfrac{1}{8}D_{\ov e}\Lambda^{\ov d\ov c}G^{\ov e}{}_{\un b}{}^{\un c}-\tfrac{1}{4}D^{\un c}D^{\ov c}\Lambda_{\ov e\ov f}G^{\ov f\ov e\ov d}{}_{\un b}-\tfrac{1}{4}D_{\un d}D_{\ov e}\Lambda^{\ov d\ov c}G^{\ov e}{}_{\un b}{}^{\un c\un d}\big]$\allowbreak\ $+F_{\ov c\un b\un c}\big[G_{\ov d}{}^{\un c}{}_{\ov e\un d}\big(-\tfrac{1}{2}D^{\ov a}D^{\ov c}D^{\un d}\Lambda^{\ov e\ov d}-\tfrac{1}{2}D^{\ov a}D^{\un d}D^{\ov c}\Lambda^{\ov e\ov d}\big)+\tfrac{1}{2}D^{\ov a}D^{\ov c}D_{\ov d}\Lambda_{\ov e\ov f}G^{\ov f\ov e\ov d\un c}\big]$\allowbreak\ $+\tfrac{1}{2}F_{\ov c\un c\un d}D^{\un d}D^{\ov c}\Lambda_{\ov d\ov e}G^{\ov a\ov d\un c\ov e}{}_{\un b}$\allowbreak\ $%
-\tfrac{1}{4}F_{\un b\ov c\ov d}D^{\ov a}D_{\un c}D^{\ov d}\Lambda_{\ov e\ov f}G^{\ov f\ov e\ov c\un c}$
\end{flushleft}

\paragraph*{Terms with 4 fluxes and 2 derivatives (106 terms).}\nopagebreak
\begin{flushleft}\scriptsize
$D^{\ov a}\Lambda_{\ov c\ov d}\big[G^{\ov d}{}_{\un c\ov e\un d}\big(D^{\un c}F_{\un b\un e}{}^{\un d}F^{\un e\ov e\ov c}-G^{\un d\ov e\ov c}{}_{\un b}{}^{\un c}-G^{\un c\ov e\ov c}{}_{\un b}{}^{\un d}+G^{\un c\ov e}{}_{\un b}{}^{\ov c\un d}+G^{\un c\ov c\un d\ov e}{}_{\un b}+\tfrac{1}{2}G_{\un b}{}^{\ov c\un c\ov e\un d}-G^{\un c\ov c}{}_{\un b}{}^{\ov e\un d}+G_{\un b}{}^{\ov e\ov c\un c\un d}\big)+F^{\ov d}{}_{\ov e\un c}\big(F^{\ov c}{}_{\ov f\un d}\{-G^{\un c\ov e}{}_{\un b}{}^{\ov f\un d}-\tfrac{1}{4}G_{\un b}{}^{\ov f\un d\ov e\un c}\}-\tfrac{1}{4}D^{\ov c}F_{\un b\ov f\ov g}G^{\ov g\ov f\ov e\un c}-D_{\ov f}F^{\un c\ov e}{}_{\ov g}G^{\ov g\ov c\ov f}{}_{\un b}+\tfrac{1}{2}D^{\ov c}F^{\un c}{}_{\ov f\ov g}G^{\ov g\ov f\ov e}{}_{\un b}-\tfrac{1}{4}D^{\ov e}F^{\un c}{}_{\ov f\ov g}G^{\ov g\ov f\ov c}{}_{\un b}+D_{\un d}F_{\un b\ov f}{}^{\ov c}G^{\ov f\un d\ov e\un c}%
-\tfrac{3}{4}D_{\un b}F_{\un d\ov f}{}^{\ov c}G^{\ov e\un c\ov f\un d}\big)+G_{\ov e\un c}{}^{\ov c}{}_{\un d}\big(\tfrac{1}{2}G^{\un c\ov e\un d\ov d}{}_{\un b}+\tfrac{1}{4}G^{\un d\ov e\un c\ov d}{}_{\un b}+G_{\un b}{}^{\ov d\un c\ov e\un d}-G^{\un c\ov d}{}_{\un b}{}^{\ov e\un d}+\tfrac{1}{2}G_{\un b}{}^{\ov e\un c\ov d\un d}-G^{\un c\ov e}{}_{\un b}{}^{\ov d\un d}\big)+G_{\ov e\ov f}{}^{\ov c}{}_{\un c}\big(-\tfrac{1}{4}G_{\un b}{}^{\ov d\un c\ov f\ov e}+\tfrac{1}{2}G^{\un c\ov d}{}_{\un b}{}^{\ov f\ov e}+\tfrac{1}{2}G^{\un c\ov f\ov e\ov d}{}_{\un b}-\tfrac{1}{4}G_{\un b}{}^{\ov f\ov e\ov d\un c}-\tfrac{1}{2}F_{\un b}{}^{\un c}{}_{\un d}D^{\ov d}F^{\un d\ov f\ov e}\big)+G_{\ov e}{}^{\ov c}{}_{\ov f\un c}\big(G^{\un c\ov d\ov e\ov f}{}_{\un b}-\tfrac{1}{2}G_{\un b}{}^{\ov d\ov e\ov f\un c}+\tfrac{1}{2}G^{\ov f\ov e\un c\ov d}{}_{\un b}-\tilde G^{\ov d\ov e\un c\ov f}{}_{\un b}%
-F_{\un b}{}^{\un c}{}_{\un d}D^{\ov f}F^{\un d\ov d\ov e}\big)+G^{\ov d}{}_{\un b\ov e\un c}\big(F^{\ov c}{}_{\ov f\un d}\{\tfrac{5}{4}D^{\un d}F^{\un c\ov e\ov f}-\tfrac{3}{4}D^{\un c}F^{\un d\ov e\ov f}\}+F^{\ov e}{}_{\ov f\un d}\{\tfrac{1}{2}D^{\un d}F^{\un c\ov f\ov c}-\tfrac{1}{4}D^{\un c}F^{\un d\ov f\ov c}\}-\tfrac{1}{2}F_{\ov f}{}^{\un c}{}_{\un d}D^{\ov f}F^{\un d\ov e\ov c}\big)+G^{\ov c}{}_{\un c}{}^{\ov d}{}_{\un d}\big(F_{\ov e}{}^{\un c}{}_{\un e}\{\tfrac{1}{2}D_{\un b}F^{\ov e\un d\un e}-D^{\un e}F^{\ov e\un d}{}_{\un b}\}-\tfrac{1}{16}G_{\un b}{}^{\un c\un d}+\tfrac{1}{4}G^{\un c}{}_{\un b}{}^{\un d}\big)+F_{\ov e\ov f\un c}\big(G^{\ov f}{}_{\un b}{}^{\ov c}{}_{\un d}\{D^{\un c}F^{\un d\ov d\ov e}-D^{\un d}F^{\un c\ov d\ov e}\}-\tfrac{1}{2}D^{\ov e}F^{\un c\ov d}{}_{\ov g}G^{\ov g\ov c\ov f}{}_{\un b}\big)%
+D_{\ov e}F^{\ov c}{}_{\ov f\un c}\big(-F^{\ov e}{}_{\un d\un b}G^{\ov f\un d\ov d\un c}-F^{\ov e}{}_{\un d}{}^{\un c}G^{\ov f}{}_{\un b}{}^{\ov d\un d}\big)+D^{\ov d}F_{\ov e\ov f\un c}\big(\tfrac{1}{2}F^{\ov c}{}_{\un d\un b}G^{\ov f\un d\ov e\un c}-\tfrac{1}{4}F_{\un b\ov g}{}^{\ov c}G^{\ov f\ov e\ov g\un c}\big)+G_{\un c\un d}\big(\tfrac{3}{16}G_{\un b}{}^{\ov c\un c\ov d\un d}+\tfrac{1}{4}G^{\un c\ov d}{}_{\un b}{}^{\ov c\un d}\big)+F^{\ov c}{}_{\ov e\un c}\big(-2D^{\un c}F_{\un d\ov f}{}^{\ov e}G^{\ov f}{}_{\un b}{}^{\ov d\un d}-2F_{\un b\un d\un e}G^{\un c\ov e\un e\ov d\un d}\big)+\tfrac{1}{2}F^{\ov d}{}_{\un c\un d}D^{\ov c}F_{\un b\ov e\ov f}G^{\ov f\un d\ov e\un c}-G_{\ov e\un b\ov f\un c}G^{\ov d\ov e\ov f\ov c\un c}+\tfrac{1}{2}G^{\ov d}{}_{\ov e}{}^{\ov c}{}_{\un c}G^{\ov e}{}_{\un b}{}^{\un c}-\tfrac{1}{2}G^{\ov d}{}_{\ov e\ov f\un c}\tilde G^{\ov e\ov c}{}_{\un b}{}^{\ov f\un c}%
+\tfrac{1}{4}G_{\ov e\ov f}{}^{\ov d}{}_{\un c}\tilde G^{\ov f\ov e\un c\ov c}{}_{\un b}+F_{\un c\un d\un e}D^{\un c}F_{\un b\ov e}{}^{\ov c}G^{\ov e\un d\ov d\un e}\big]$\allowbreak\ $+D_{\un c}\Lambda_{\ov c\ov d}\big[G^{\ov d}{}_{\un b\ov e\un d}\big(\tfrac{1}{2}D^{\ov a}F^{\un c}{}_{\un e}{}^{\un d}F^{\un e\ov e\ov c}-\tfrac{3}{4}G^{\ov a\ov c\un c\ov e\un d}+\tfrac{1}{2}G^{\ov a\ov e\un c\ov c\un d}-\tfrac{1}{4}G^{\ov a\ov e\un d\ov c\un c}+\tfrac{1}{2}G^{\ov a\ov c\un d\ov e\un c}+\tfrac{1}{2}F^{\un c}{}_{\un e}{}^{\un d}D^{\ov a}F^{\un e\ov e\ov c}\big)+F_{\ov e\ov f\un d}\big(-\tfrac{1}{16}D^{\ov a}F^{\un d\ov d\ov c}G^{\ov f}{}_{\un b}{}^{\ov e\un c}-\tfrac{1}{4}D^{\ov a}F^{\ov d\un d\un c}G^{\ov f\ov e\ov c}{}_{\un b}+\tfrac{1}{4}F^{\un d\ov f\ov c}G^{\ov a\ov e\un c\ov d}{}_{\un b}%
+\tfrac{1}{4}D^{\ov a}F^{\un d\ov f\ov c}G^{\ov d}{}_{\un b}{}^{\ov e\un c}\big)+D^{\ov a}F^{\ov c}{}_{\ov e}{}^{\un c}\big(F^{\ov d}{}_{\ov f\un d}\{-\tfrac{1}{2}G^{\ov e}{}_{\un b}{}^{\ov f\un d}+G^{\ov f}{}_{\un b}{}^{\ov e\un d}\}+F_{\un b\un d\un e}G^{\ov d\un d\ov e\un e}\big)+G^{\ov a}{}_{\ov e\un d}{}^{\ov d}{}_{\un b}\big(\tfrac{1}{2}G^{\ov e\un c\ov c\un d}-\tfrac{1}{4}G^{\ov e\un d\ov c\un c}+\tfrac{1}{2}F^{\un c}{}_{\un e}{}^{\un d}F^{\un e\ov e\ov c}\big)+F^{\ov c\ov d}{}_{\un d}\big(-\tfrac{1}{16}D^{\ov a}F^{\un c}{}_{\ov e\ov f}G^{\ov e}{}_{\un b}{}^{\ov f\un d}+\tfrac{1}{16}D^{\ov a}F^{\un d}{}_{\ov e\ov f}G^{\ov f}{}_{\un b}{}^{\ov e\un c}+\tfrac{1}{8}F_{\un b}{}^{\un d}{}_{\un e}G^{\ov a\un c\un e}\big)+G^{\ov c}{}_{\un b}{}^{\ov d}{}_{\un d}\big(\tfrac{3}{16}G^{\ov a\un c\un d}+\tfrac{1}{16}G^{\ov a\un d\un c}\big)%
-\tfrac{1}{2}F_{\ov e\un d\un b}D^{\ov a}F^{\ov e}{}_{\un e}{}^{\un c}G^{\ov c\un d\ov d\un e}+\tfrac{1}{4}G_{\ov e\ov f}{}^{\ov c}{}_{\un b}G^{\ov a\ov f\ov e\ov d\un c}+\tfrac{1}{2}G_{\ov e}{}^{\ov c}{}_{\ov f\un b}G^{\ov a\ov d\ov e\ov f\un c}+\tfrac{1}{16}G^{\ov a\ov d}{}_{\un d}{}^{\ov c}{}_{\un b}G^{\un c\un d}+\tfrac{1}{4}D^{\ov a}F_{\un d\ov e\ov f}F^{\un d\ov f\ov c}G^{\ov d}{}_{\un b}{}^{\ov e\un c}\big]$\allowbreak\ $+F_{\ov c\ov d\un c}\big[G_{\ov e\un b\ov f\un d}\big(\tfrac{1}{16}D^{\ov a}D^{\un d}\Lambda^{\ov d\ov c}F^{\un c\ov f\ov e}+\tfrac{1}{2}D^{\ov a}D^{\un d}\Lambda^{\ov f\ov c}F^{\un c\ov d\ov e}+\tfrac{1}{2}F^{\ov d\un d\un c}D^{\ov a}D^{\ov c}\Lambda^{\ov f\ov e}\big)+G_{\ov e\un b}{}^{\ov c}{}_{\un d}\big(%
-D^{\ov a}D^{\un c}\Lambda^{\ov d}{}_{\ov f}F^{\un d\ov f\ov e}+\tfrac{1}{4}F^{\un c\ov d}{}_{\ov f}D^{\ov a}D^{\un d}\Lambda^{\ov f\ov e}+\tfrac{1}{2}F_{\un e}{}^{\un c\un d}D^{\ov a}D^{\un e}\Lambda^{\ov d\ov e}\big)+D^{\ov a}F_{\ov e\ov f}{}^{\un c}\big(\tfrac{1}{8}D_{\ov g}\Lambda^{\ov f\ov e}G^{\ov d\ov c\ov g}{}_{\un b}+\tfrac{1}{8}D_{\ov g}\Lambda^{\ov d\ov c}G^{\ov f\ov e\ov g}{}_{\un b}\big)+F_{\ov e\un b\un d}\big(-D^{\ov a}D^{\ov e}\Lambda_{\ov f}{}^{\ov c}G^{\ov d\un d\ov f\un c}+D^{\ov a}D^{\ov e}\Lambda^{\ov d}{}_{\ov f}G^{\ov f\un d\ov c\un c}\big)+F_{\un b}{}^{\un c}{}_{\un d}\big(-\tfrac{1}{2}D^{\ov a}D^{\ov d}\Lambda_{\ov e\ov f}G^{\ov f\ov e\ov c\un d}%
-\tfrac{1}{8}D^{\ov a}D_{\un e}\Lambda^{\ov d\ov c}G^{\un d\un e}\big)-\tfrac{1}{4}F^{\un c\ov d}{}_{\ov e}D^{\ov a}D^{\ov c}\Lambda_{\ov f\ov g}G^{\ov g\ov f\ov e}{}_{\un b}-F_{\un b\un d\un e}D^{\ov a}D^{\un c}\Lambda^{\ov d}{}_{\ov e}G^{\ov e\un d\ov c\un e}\big]$\allowbreak\ $+D^{\ov a}D_{\un c}\Lambda_{\ov c\ov d}\big[G^{\ov d}{}_{\un b\ov e\un d}\big(-\tfrac{3}{4}G^{\ov e\un d\ov c\un c}+\tfrac{1}{2}G^{\ov e\un c\ov c\un d}\big)+\tfrac{1}{4}G_{\ov e\ov f}{}^{\ov c}{}_{\un b}G^{\ov f\ov e\ov d\un c}-\tfrac{1}{2}F_{\ov e\un d\un b}F^{\ov e}{}_{\un e}{}^{\un c}G^{\ov c\un d\ov d\un e}+\tfrac{3}{16}G^{\ov c}{}_{\un b}{}^{\ov d}{}_{\un d}G^{\un c\un d}\big]$\allowbreak\ $+D^{\ov a}D_{\ov c}\Lambda_{\ov d\ov e}\big[G^{\ov e\ov d}{}_{\ov f\un c}\big(\tfrac{1}{4}G^{\ov c}{}_{\un b}{}^{\ov f\un c}%
-\tfrac{1}{2}G^{\ov f}{}_{\un b}{}^{\ov c\un c}\big)-G^{\ov e}{}_{\un c}{}^{\ov d}{}_{\un d}\tilde G^{\ov c}{}_{\un b}{}^{\un c\un d}\big]$
\end{flushleft}

\paragraph*{Terms with 5 fluxes and 1 derivative (30 terms).}\nopagebreak
\begin{flushleft}\scriptsize
$D^{\ov a}\Lambda_{\ov c\ov d}\big[G^{\ov d}{}_{\un c\ov e\un d}\big(F_{\un b}{}^{\un c}{}_{\un e}\{G^{\ov e\un e\ov c\un d}-\tfrac{1}{2}G^{\ov e\un d\ov c\un e}+F^{\un e}{}_{\un f}{}^{\un d}F^{\un f\ov e\ov c}\}+F^{\un c\ov e}{}_{\ov f}G^{\ov f}{}_{\un b}{}^{\ov c\un d}-F^{\un d\ov e}{}_{\ov f}G^{\ov f}{}_{\un b}{}^{\ov c\un c}+\tfrac{1}{2}F^{\un c}{}_{\ov f}{}^{\ov c}G^{\ov e}{}_{\un b}{}^{\ov f\un d}+F_{\un b}{}^{\un c\un d}F_{\un e}{}^{\ov e}{}_{\ov f}F^{\un e\ov f\ov c}-\tfrac{1}{2}F_{\un b\un e}{}^{\un d}G^{\ov e\un e\ov c\un c}+F^{\un c\un d}{}_{\un e}G^{\ov e}{}_{\un b}{}^{\ov c\un e}\big)+G^{\ov d}{}_{\un b\ov e\un c}\big(F^{\ov c}{}_{\ov f\un d}\{G^{\ov e\un d\ov f\un c}-\tfrac{3}{4}G^{\ov e\un c\ov f\un d}\}+\tfrac{1}{2}F_{\ov f}{}^{\un c}{}_{\un d}G^{\ov e\ov c\ov f\un d}+\tfrac{1}{2}F_{\un d}{}^{\ov e}{}_{\ov f}G^{\ov f\un d\ov c\un c}-F_{\un d\un e}{}^{\un c}G^{\ov e\un d\ov c\un e}\big)+F^{\ov d}{}_{\ov e\un c}\big(\tfrac{1}{4}G_{\ov f\ov g}{}^{\ov c}{}_{\un b}G^{\ov g\ov f\ov e\un c}+\tfrac{3}{16}G^{\ov c}{}_{\un b}{}^{\ov e}{}_{\un d}G^{\un c\un d}-\tfrac{3}{16}G^{\ov e}{}_{\un b}{}^{\ov c}{}_{\un d}G^{\un d\un c}-\tfrac{1}{4}F_{\un d\ov f}{}^{\ov c}F^{\un c\ov e}{}_{\ov g}G^{\ov g}{}_{\un b}{}^{\ov f\un d}-G_{\ov f\un b}{}^{\ov c}{}_{\un d}G^{\ov e\un c\ov f\un d}\big)+G^{\ov c}{}_{\un c}{}^{\ov d}{}_{\un d}\big(F_{\ov e}{}^{\un d}{}_{\un e}\{-\tfrac{1}{2}G^{\ov e\un e\un c}{}_{\un b}+\tfrac{1}{2}G^{\ov e}{}_{\un b}{}^{\un c\un e}+\tfrac{1}{2}\tilde G^{\ov e\un c}{}_{\un b}{}^{\un e}\}+\tfrac{1}{4}F_{\un b}{}^{\un c}{}_{\un e}G^{\un e\un d}\big)+G_{\ov e\ov f}{}^{\ov d}{}_{\un c}\big(-\tfrac{1}{2}F^{\ov c}{}_{\un d\un b}G^{\ov f\un d\ov e\un c}+\tfrac{1}{4}F_{\un b\ov g}{}^{\ov c}G^{\ov f\ov e\ov g\un c}+\tfrac{1}{4}F_{\un b\un d}{}^{\un c}G^{\ov f\ov e\ov c\un d}\big)+G_{\ov e\un b\ov f\un c}\big(-\tfrac{1}{8}F_{\un d}{}^{\ov f\ov e}G^{\ov d\un c\ov c\un d}+\tfrac{1}{2}F^{\ov d\un c}{}_{\un d}G^{\ov f\ov e\ov c\un d}\big)+\tfrac{1}{2}F_{\un c\ov e\ov f}G^{\ov f\ov e}{}_{\ov g\un b}G^{\ov d\ov g\ov c\un c}-\tfrac{1}{2}F_{\ov e\un c\un d}G_{\ov f\un b}{}^{\ov c\un c}G^{\ov d\ov f\ov e\un d}\big]$
\end{flushleft}

}

\section{The second-order Lagrangian}
\label{app:R2}

The Lagrangian $\cR^{(2,0)}$, of second order in $b$, was obtained in \cite{BLM2}. In the basis used in this paper it has $224$ terms, distributed as in table \ref{tab:terms}. Together with $\cR^{(0,0)}$ and $\cR^{(1,0)}$ it is invariant under the transformations \eqref{gGS1}, up to total derivatives and the identities \eqref{idsdouble} and \eqref{dilidsdouble}. It is displayed below in the notation of appendix \ref{app:gs3}, with the bilinears \eqref{Gdefs} and the factorized form described there; the terms without derivatives are the ones used in appendix \ref{sec:throatsteps}.

\paragraph*{Terms with 2 fluxes and 4 derivatives (3 terms).}\nopagebreak
\begin{flushleft}\scriptsize
$-D_{\ov a}D_{\ov b}F_{\un d\ov c\ov d}D^{\ov a}D^{\ov b}F^{\un d\ov d\ov c}%
-\tfrac{1}{2}D_{\un d}D_{\ov a}F^{\un d}{}_{\ov b\ov c}D_{\un e}D^{\ov a}F^{\un e\ov c\ov b}%
-\tfrac{1}{2}D_{\un d}D_{\ov a}F_{\un e\ov b\ov c}D^{\un e}D^{\ov a}F^{\un d\ov c\ov b}$
\end{flushleft}

\paragraph*{Terms with 3 fluxes and 3 derivatives (23 terms).}\nopagebreak
\begin{flushleft}\scriptsize
$F_{\un d\ov a\ov b}\big[-2D_{\ov c}F_{\un e\ov d}{}^{\un d}D^{\ov c}D^{\ov d}F^{\un e\ov b\ov a}-D_{\un e}F^{\un e}{}_{\ov c}{}^{\un d}D_{\un f}D^{\ov c}F^{\un f\ov b\ov a}\big]%
-F_{\un d\ov a\un e}D^{\un d}F^{\un e}{}_{\ov b\ov c}D_{\un f}D^{\ov a}F^{\un f\ov c\ov b}%
-\tfrac{1}{2}F_{\un d\un e\un f}D_{\ov a}F^{\un d}{}_{\ov b\ov c}D^{\un e}D^{\ov a}F^{\un f\ov c\ov b}%
+G_{\ov a\ov b\ov c\ov d\un d}\big[2D^{\ov a}D^{\ov d}F^{\un d\ov c\ov b}+\tfrac{3}{2}D^{\ov d}D^{\ov a}F^{\un d\ov c\ov b}\big]%
+G_{\ov a\ov b\un d\ov c\un e}\big[2D^{\ov a}D^{\un d}F^{\un e\ov c\ov b}+4D^{\ov a}D^{\un e}F^{\un d\ov b\ov c}+4D^{\un d}D^{\ov a}F^{\un e\ov c\ov b}+4D^{\un e}D^{\ov a}F^{\un d\ov b\ov c}\big]%
+G_{\ov a\ov b\un d}\big[2D_{\un e}D^{\un d}F^{\un e\ov a\ov b}+D_{\un e}D^{\un e}F^{\un d\ov b\ov a}\big]%
+G_{\un d\ov a\ov b\ov c\un e}D^{\un e}D^{\ov c}F^{\un d\ov b\ov a}%
+G_{\un d\ov a\un e\ov b\ov c}D^{\un e}D^{\ov a}F^{\un d\ov c\ov b}%
+G_{\un d\ov a\un e\ov b\un f}\big[D^{\un e}D^{\un d}F^{\un f\ov b\ov a}+2D^{\un e}D^{\un f}F^{\un d\ov a\ov b}\big]%
+D_{\ov a}F_{\un d\ov b\ov c}\big[\tfrac{1}{2}D^{\un d}D^{\ov a}F_{\un e}{}^{\ov c\ov b}F^{\un e}+\tfrac{3}{2}D_{\un e}D^{\ov a}F^{\un e\ov c\ov b}F^{\un d}\big]%
+D_{\un d}F_{\un e\ov a\ov b}\big[2D^{\ov b}F^{\un e}{}_{\ov c\ov d}D^{\ov a}F^{\un d\ov d\ov c}-11D_{\ov c}F^{\un d\ov b}{}_{\ov d}D^{\ov c}F^{\un e\ov d\ov a}-2D_{\un f}F^{\un d\ov b}{}_{\ov c}D^{\un e}F^{\un f\ov c\ov a}\big]%
+\tilde G_{\ov a\ov b\un d\ov c\un e}\big[2D^{\un d}D^{\ov c}F^{\un e\ov b\ov a}-2D^{\un e}D^{\ov c}F^{\un d\ov b\ov a}\big]$
\end{flushleft}

\paragraph*{Terms with 4 fluxes and 2 derivatives (98 terms).}\nopagebreak
\begin{flushleft}\scriptsize
$F_{\un d\ov a\ov b}\big[-\tfrac{5}{16}F^{\un d}{}_{\ov c\ov d}D_{\un e}F^{\un e\ov b\ov a}D_{\un f}F^{\un f\ov d\ov c}+D^{\un d}F_{\un e}{}^{\ov b\ov a}\big(-\tfrac{3}{8}F^{\un e}{}_{\ov c\ov d}D_{\un f}F^{\un f\ov d\ov c}-\tfrac{1}{16}D_{\un f}F^{\un e}{}_{\ov c\ov d}F^{\un f\ov d\ov c}\big)\big]%
+F_{\un d\ov a\un e}\big[-\tfrac{1}{2}F_{\un f}{}^{\ov a}{}_{\un g}D^{\un d}F^{\un e}{}_{\ov b\ov c}D^{\un f}F^{\un g\ov c\ov b}+\tfrac{3}{2}D^{\un d}F^{\un e}{}_{\ov b\ov c}D^{\ov a}F_{\un f}{}^{\ov c\ov b}F^{\un f}\big]%
+G_{\ov a\ov b\ov c\ov d\un d}\big[-2G^{\ov a\ov c\ov b\ov d\un d}-\tfrac{3}{2}G^{\ov d\ov c\ov b\ov a\un d}\big]%
+G_{\ov a\ov b\ov c\un d}\big[\tfrac{1}{2}F^{\un d}{}_{\un e\un f}D^{\un e}D^{\ov c}F^{\un f\ov b\ov a}-2F_{\un e\ov d}{}^{\ov c}D^{\un d}D^{\ov d}F^{\un e\ov b\ov a}+\tfrac{3}{2}F_{\un e\ov d}{}^{\un d}D^{\ov d}D^{\ov c}F^{\un e\ov b\ov a}-2F_{\un e}{}^{\ov c}{}_{\ov d}D^{\un e}D^{\ov d}F^{\un d\ov b\ov a}-\tfrac{1}{2}D^{\un d}D^{\ov c}F_{\un e}{}^{\ov b\ov a}F^{\un e}-\tfrac{3}{2}D_{\un e}D^{\ov c}F^{\un e\ov b\ov a}F^{\un d}\big]%
+G_{\ov a\ov b\un d\ov c\un e}\big[\tfrac{3}{2}F^{\un d\ov a}{}_{\un f}D^{\un f}F^{\un e\ov c\ov b}+8F_{\un f}{}^{\un d\un e}D^{\ov a}F^{\un f\ov b\ov c}-4G^{\ov a\ov b\un d\ov c\un e}+4G^{\ov a\ov c\un d\ov b\un e}-2G^{\ov a\ov c\un e\ov b\un d}-7G^{\un e\ov b\ov c\ov a\un d}-4\tilde G^{\ov b\ov c\un d\ov a\un e}+4\tilde G^{\ov b\ov c\un e\ov a\un d}\big]%
+G_{\ov a\ov b\un d}\big[F_{\un e\ov c}{}^{\ov a}D^{\un e}F^{\un d\ov b\ov c}-G^{\ov a\ov b\un d}+G^{\ov b\ov a\un d}-3D^{\un d}F_{\un e}{}^{\ov a\ov b}F^{\un e}-\tfrac{3}{2}D_{\un e}F^{\un d\ov b\ov a}F^{\un e}\big]%
+G_{\ov a\un d\ov b\un e}\big[F^{\un d}{}_{\un f\un g}\big(D^{\un f}D^{\un e}F^{\un g\ov a\ov b}+\tfrac{1}{2}D^{\un f}D^{\un g}F^{\un e\ov b\ov a}\big)+F_{\un f\ov c}{}^{\un d}\big(3D^{\ov c}D^{\un e}F^{\un f\ov a\ov b}+\tfrac{3}{2}D^{\ov c}D^{\un f}F^{\un e\ov b\ov a}+4D^{\un f}D^{\ov c}F^{\un e\ov b\ov a}\big)+4F_{\un f\ov c}{}^{\un e}D^{\un d}D^{\ov c}F^{\un f\ov b\ov a}+F_{\un f}{}^{\ov b}{}_{\ov c}\big(2D^{\un d}D^{\un e}F^{\un f\ov c\ov a}-4D^{\un d}D^{\un f}F^{\un e\ov c\ov a}+2D^{\un e}D^{\un f}F^{\un d\ov c\ov a}\big)+D^{\ov a}F^{\un d}{}_{\ov c\ov d}D^{\ov b}F^{\un e\ov d\ov c}-2D^{\ov b}F^{\un d}{}_{\ov c\ov d}D^{\ov a}F^{\un e\ov d\ov c}+11D^{\un d}F_{\un f\ov c}{}^{\ov a}D^{\un f}F^{\un e\ov b\ov c}-6D^{\un d}F_{\un f}{}^{\ov b}{}_{\ov c}D^{\un f}F^{\un e\ov c\ov a}-\tfrac{1}{2}D^{\un d}D_{\un f}F^{\un e\ov b\ov a}F^{\un f}+2D^{\un e}F_{\un f\ov c}{}^{\ov a}D^{\un d}F^{\un f\ov b\ov c}+4D^{\un e}F_{\un f\ov c}{}^{\un d}D^{\ov c}F^{\un f\ov b\ov a}-6D^{\un e}F_{\un f}{}^{\ov b}{}_{\ov c}D^{\un d}F^{\un f\ov c\ov a}-D^{\un e}D^{\un d}F_{\un f}{}^{\ov b\ov a}F^{\un f}+6D_{\ov c}F^{\un e\ov b}{}_{\ov d}D^{\ov c}F^{\un d\ov d\ov a}-8D_{\ov c}F^{\un e}{}_{\ov d}{}^{\ov a}D^{\ov c}F^{\un d\ov b\ov d}+2D_{\ov c}F_{\un f}{}^{\un d\un e}D^{\ov c}F^{\un f\ov a\ov b}+4D_{\un f}F^{\un e}{}_{\ov c}{}^{\un d}D^{\ov c}F^{\un f\ov a\ov b}+D_{\un f}F^{\un f\ov b}{}_{\ov c}D^{\un e}F^{\un d\ov c\ov a}+D_{\un f}F^{\un f\un d\un e}D_{\un g}F^{\un g\ov a\ov b}-2D_{\un f}F^{\un f}{}_{\ov c}{}^{\ov a}D^{\un e}F^{\un d\ov b\ov c}+D_{\un f}F_{\un g}{}^{\un d\un e}D^{\un g}F^{\un f\ov a\ov b}-3D_{\un f}D^{\un e}F^{\un f\ov a\ov b}F^{\un d}-\tfrac{3}{2}D_{\un f}D^{\un f}F^{\un e\ov b\ov a}F^{\un d}\big]%
+G_{\ov a\un d\un e}\big[\tfrac{1}{2}F^{\un d}{}_{\un f\un g}D^{\un f}F^{\un g\ov a\un e}-2F_{\un f\ov b}{}^{\ov a}D^{\un d}F^{\un f\ov b\un e}+F_{\un f\ov b}{}^{\un d}\big(2D^{\ov a}F^{\un f\ov b\un e}+\tfrac{3}{2}D^{\ov b}F^{\un f\ov a\un e}\big)+F_{\un f\ov b}{}^{\un e}\big(-2D^{\un d}F^{\un f\ov a\ov b}-2D^{\un f}F^{\un d\ov b\ov a}\big)-2F_{\un f}{}^{\ov a}{}_{\ov b}D^{\un f}F^{\un d\ov b\un e}-\tfrac{1}{2}G^{\ov a\un d\un e}-\tfrac{1}{2}D^{\un d}F_{\un f}{}^{\ov a\un e}F^{\un f}-\tfrac{3}{2}D_{\un f}F^{\un f\ov a\un e}F^{\un d}\big]%
+G_{\un d\ov a\ov b\ov c\un e}\big[\tfrac{1}{2}F_{\un f}{}^{\un d\un e}D^{\ov c}F^{\un f\ov b\ov a}-\tfrac{1}{2}G^{\un e\ov b\ov a\ov c\un d}-\tfrac{1}{2}D^{\ov c}F^{\un d\ov b\ov a}F^{\un e}-2\tilde G^{\ov b\ov a\un d\ov c\un e}+2\tilde G^{\ov b\ov a\un e\ov c\un d}\big]%
+G_{\un d\ov a\ov b\un e\un f}G^{\un e\ov a\un f\ov b\un d}%
+G_{\un d\ov a\un e\ov b\un f}\big[2F^{\un d\un e\un f}D_{\un g}F^{\un g\ov a\ov b}+\tfrac{11}{2}F^{\un d}{}_{\ov c}{}^{\un f}D^{\ov c}F^{\un e\ov b\ov a}+3F^{\un e}{}_{\ov c}{}^{\un f}D^{\ov c}F^{\un d\ov a\ov b}+\tfrac{1}{2}F^{\un f\un d}{}_{\un g}D^{\un g}F^{\un e\ov a\ov b}+3F^{\un f}{}_{\un g}{}^{\un e}D^{\un g}F^{\un d\ov a\ov b}+\tfrac{1}{2}F_{\un g}{}^{\un d\un e}D^{\un g}F^{\un f\ov b\ov a}-G^{\un e\ov a\un d\ov b\un f}+G^{\un e\ov b\un d\ov a\un f}+5G^{\un e\ov b\un f\ov a\un d}-4G^{\un f\ov b\un e\ov a\un d}-\tfrac{1}{2}D^{\un d}F^{\un f\ov b\ov a}F^{\un e}-2D^{\un f}F^{\un d\ov a\ov b}F^{\un e}-\tfrac{1}{2}D^{\un f}F^{\un e\ov b\ov a}F^{\un d}\big]%
+G_{\un d\un e\un f}\big[F^{\un d}{}_{\ov a}{}^{\un e}D_{\un g}F^{\un g\ov a\un f}+F_{\un g\ov a}{}^{\un e}D^{\un g}F^{\un d\ov a\un f}-\tfrac{3}{16}G^{\un e\un d\un f}+\tfrac{3}{8}G^{\un f\un d\un e}-\tfrac{7}{16}G^{\un f\un e\un d}\big]%
+G_{\un d\un e}\big[\tfrac{1}{4}D^{\un d}F^{\un e}{}_{\ov a\ov b}D_{\un f}F^{\un f\ov b\ov a}-\tfrac{1}{2}D^{\un d}F_{\un f\ov a\ov b}D^{\un e}F^{\un f\ov b\ov a}+\tfrac{1}{2}D_{\ov a}F^{\un d}{}_{\ov b\ov c}D^{\ov a}F^{\un e\ov c\ov b}+D_{\ov a}F_{\un f\ov b}{}^{\un d}D^{\ov a}F^{\un f\ov b\un e}+\tfrac{3}{4}D_{\un f}F^{\un d}{}_{\ov a\ov b}D^{\un e}F^{\un f\ov b\ov a}+\tfrac{1}{2}D_{\un f}F^{\un f}{}_{\ov a}{}^{\un d}D_{\un g}F^{\un g\ov a\un e}+\tfrac{1}{2}D_{\un f}F_{\un g\ov a}{}^{\un d}D^{\un g}F^{\un f\ov a\un e}\big]%
-D_{\ov a}F_{\un d\ov b\ov c}D^{\ov a}F_{\un e}{}^{\ov c\ov b}F^{\un d}F^{\un e}%
+\tilde G_{\ov a\ov b\un d\ov c\un e}\big[2F_{\un f}{}^{\un e\un d}D^{\ov c}F^{\un f\ov b\ov a}+\tilde G^{\ov b\ov a\un d\ov c\un e}\big]$
\end{flushleft}

\paragraph*{Terms with 5 fluxes and 1 derivative (70 terms).}\nopagebreak
\begin{flushleft}\scriptsize
$G_{\ov a\un d\ov b\un e}\big[\tfrac{1}{2}F^{\un d}{}_{\un f\un g}F_{\un h}{}^{\ov b\ov a}D^{\un f}F^{\un g\un h\un e}+8F^{\un d}{}_{\un f}{}^{\un e}F_{\un g}{}^{\ov b}{}_{\ov c}D^{\un f}F^{\un g\ov c\ov a}-2F_{\un f\ov c}{}^{\ov a}D^{\un f}F^{\un e\ov b\ov c}F^{\un d}-2F_{\un f\ov c}{}^{\ov b}D^{\un e}F^{\un f\ov a\ov c}F^{\un d}+F_{\un f\ov c}{}^{\un d}\big(2F^{\un f\ov c}{}_{\un g}D^{\un g}F^{\un e\ov b\ov a}+\tfrac{3}{2}F_{\un g}{}^{\ov b\ov a}D^{\ov c}F^{\un f\un g\un e}\big)-3F_{\un f\un g}{}^{\un e}D^{\un f}F^{\un g\ov b\ov a}F^{\un d}+F_{\un f}{}^{\ov b\ov a}\big(-\tfrac{1}{2}D^{\un e}F_{\un g}{}^{\un d\un f}F^{\un g}-\tfrac{3}{2}D_{\un g}F^{\un g\un f\un e}F^{\un d}\big)+4F_{\un f}{}^{\ov b}{}_{\ov c}D^{\un f}F^{\un e\ov c\ov a}F^{\un d}+F_{\un f}{}^{\un d\un e}\big(\tfrac{1}{2}F^{\un f}{}_{\un g\un h}D^{\un g}F^{\un h\ov a\ov b}-\tfrac{3}{2}D_{\un g}F^{\un g\ov a\ov b}F^{\un f}\big)-\tfrac{1}{2}F_{\un f}{}^{\un e\un d}D^{\un f}F_{\un g}{}^{\ov b\ov a}F^{\un g}+3G^{\ov a\ov b\un e}F^{\un d}+4G^{\ov a\un e}{}_{\un f}F^{\un d\ov b\un f}-3G^{\ov b\ov a\un e}F^{\un d}-4G^{\ov b\ov a}{}_{\ov c\un f}D^{\un e}F^{\un f\ov c\un d}+G^{\ov b\un d}{}_{\ov c\un f}\big(8D^{\un e}F^{\un f\ov c\ov a}-16D^{\un f}F^{\un e\ov c\ov a}\big)-12G^{\ov b\un e}{}_{\ov c\un f}D^{\un d}F^{\un f\ov c\ov a}-2G^{\ov b\un e}{}_{\un f}F^{\un d\ov a\un f}-8G^{\un d\ov a\un e}{}_{\ov c\un f}F^{\un f\ov b\ov c}-16G^{\un d\ov a}{}_{\un f}{}^{\ov b}{}_{\un g}F^{\un e\un f\un g}-8G^{\un d\ov b\ov a}{}_{\ov c\un f}F^{\un f\ov c\un e}+G^{\un d\ov b\ov a}{}_{\un f}{}^{\un e}F^{\un f}-G^{\un e\ov a}{}_{\un f}{}^{\ov b\un d}F^{\un f}+G^{\un e\ov b}{}_{\un f}{}^{\ov a\un d}F^{\un f}+2G^{\un e\un d}{}_{\un f}F^{\un f\ov b\ov a}-4G^{\un e}{}_{\ov c\un f}{}^{\ov a\un d}F^{\un f\ov b\ov c}+2G^{\un e}{}_{\un f}D^{\un f}F^{\un d\ov b\ov a}-4G_{\ov c\un f}{}^{\un e\un d}D^{\ov c}F^{\un f\ov b\ov a}-7G_{\ov c}{}^{\ov a}{}_{\un f}{}^{\ov b\un e}F^{\un f\ov c\un d}+7G_{\ov c}{}^{\ov b}{}_{\un f}{}^{\ov a\un e}F^{\un f\ov c\un d}+4G_{\un f\ov c}{}^{\un d\ov b\ov a}F^{\un f\ov c\un e}-G_{\un f}{}^{\ov a}{}_{\un g}{}^{\ov b\un e}F^{\un d\un f\un g}+G_{\un f}{}^{\ov b}{}_{\un g}{}^{\ov a\un e}F^{\un d\un f\un g}+2G_{\un f}{}^{\un d}D^{\un e}F^{\un f\ov b\ov a}+4D^{\un d}F_{\un f}{}^{\ov b\ov a}F^{\un f}F^{\un e}+2D_{\un f}F^{\un e\ov b\ov a}F^{\un f}F^{\un d}+4\tilde G^{\ov a\ov b\un e}{}_{\ov c\un f}F^{\un f\ov c\un d}-8\tilde G^{\ov a\ov b}{}_{\un f\ov c}{}^{\un e}F^{\un f\ov c\un d}-\tfrac{3}{2}\tilde G_{\ov c\un f}{}^{\un d\un e}D^{\ov c}F^{\un f\ov a\ov b}+11\tilde G_{\ov c}{}^{\un d}{}_{\un f}{}^{\un e}D^{\ov c}F^{\un f\ov b\ov a}\big]%
+G_{\ov a\un d\un e}\big[2F_{\un f\ov b}{}^{\un d}F^{\un f\ov b}{}_{\un g}F^{\un g\ov a\un e}+2F_{\un f}{}^{\ov a\un e}F^{\un f}F^{\un d}+\tfrac{3}{2}F_{\un f}{}^{\ov a}{}_{\un g}F^{\un g}{}_{\ov b}{}^{\un e}F^{\un f\ov b\un d}+4G^{\ov a}{}_{\un f\un g}{}^{\un e}F^{\un d\un f\un g}-2G_{\ov b\un f}{}^{\un d\un e}F^{\un f\ov a\ov b}-\tfrac{7}{16}G_{\un f}{}^{\un d}F^{\un f\ov a\un e}+\tfrac{13}{16}G_{\un f}{}^{\un e}F^{\ov a\un d\un f}\big]%
+G_{\un d\un e\un f}\big[-\tfrac{1}{2}F_{\un g\ov a}{}^{\un e}F^{\un d\ov a\un f}F^{\un g}-\tfrac{3}{2}F_{\un g\ov a}{}^{\un f}F^{\un d\ov a\un e}F^{\un g}+\tfrac{7}{16}G^{\un e\un d}F^{\un f}+\tfrac{3}{16}G^{\un f\un d}F^{\un e}+2G_{\ov a\un g}{}^{\un d\un f}F^{\un g\ov a\un e}+2G_{\ov a}{}^{\un d}{}_{\un g}{}^{\un e}F^{\un g\ov a\un f}+G_{\un g}{}^{\un d}F^{\un e\un g\un f}+\tfrac{9}{16}G_{\un g}{}^{\un e}F^{\un d\un f\un g}-\tfrac{3}{16}G_{\un g}{}^{\un f}F^{\un g\un d\un e}+\tfrac{1}{2}\tilde G_{\ov a}{}^{\un f\un d}{}_{\un g}F^{\un g\ov a\un e}\big]%
+G_{\un d\un e}\big[-\tfrac{13}{16}F^{\un e}{}_{\ov a\ov b}D_{\un f}F^{\un f\ov b\ov a}F^{\un d}+F_{\un f\ov a}{}^{\un d}\big(-2F_{\un g\ov b}{}^{\un e}D^{\un g}F^{\un f\ov b\ov a}+\tfrac{3}{2}F_{\un g\ov b}{}^{\un f}D^{\ov b}F^{\un g\ov a\un e}-\tfrac{3}{2}D_{\un g}F^{\un g\ov a\un e}F^{\un f}\big)-\tfrac{1}{2}F_{\un f\ov a}{}^{\un e}D^{\un f}F_{\un g}{}^{\ov a\un d}F^{\un g}+G_{\ov a\un f\un g}{}^{\un e}\big(-2D^{\un f}F^{\un g\ov a\un d}+2D^{\un g}F^{\un f\ov a\un d}\big)-\tfrac{9}{16}D_{\un f}F^{\un e}{}_{\ov a\ov b}F^{\un f\ov b\ov a}F^{\un d}+\tfrac{1}{2}\tilde G_{\ov a}{}^{\un d}{}_{\un f\un g}D^{\un f}F^{\un g\ov a\un e}\big]%
-F_{\un d\un e\un f}F^{\un f}{}_{\un g\un h}F^{\un d}{}_{\ov a\ov b}F^{\un h\ov b}{}_{\ov c}D^{\un e}F^{\un g\ov c\ov a}$
\end{flushleft}

\paragraph*{Terms with 6 fluxes and 0 derivatives (30 terms).}\nopagebreak
\begin{flushleft}\scriptsize
$G_{\ov a\un d\ov b\un e}\big[-F^{\un d\ov a}{}_{\un f}G^{\un f}{}_{\un g}F^{\un e\ov b\un g}+2F^{\un d\ov b}{}_{\un f}G^{\un f}{}_{\un g}F^{\un e\ov a\un g}+2F_{\un f}{}^{\un d}{}_{\un g}F^{\un g\ov b\ov a}F^{\un f}F^{\un e}+G^{\ov a\un d\ov b}{}_{\un f}G^{\un f\un e}-4G^{\ov b\ov a}{}_{\ov c}{}^{\un e}F_{\un f\ov d}{}^{\un d}F^{\un f\ov c\ov d}-G^{\ov b\un d\ov a}{}_{\un f}G^{\un e\un f}+4G^{\ov b\un d}{}_{\ov c\un f}G^{\ov c\un e\ov a\un f}+8G^{\ov b\un d}{}_{\ov c}{}^{\un e}F_{\un f}{}^{\ov c}{}_{\ov d}F^{\un f\ov d\ov a}+G^{\ov b\un e\ov a}{}_{\un f}\big(-2F^{\un d}F^{\un f}-4F_{\un g\ov c}{}^{\un d}F^{\un g\ov c\un f}\big)+G^{\ov b\un e}{}_{\ov c\un f}\big(-8F^{\un f\un d}{}_{\un g}F^{\un g\ov c\ov a}+2G^{\ov c\un f\ov a\un d}\big)-8G^{\ov b}{}_{\un f\ov c}{}^{\un e}F_{\un g}{}^{\un d\un f}F^{\un g\ov c\ov a}+G^{\ov b}{}_{\un f}{}^{\ov a\un e}\big(2F^{\un d}F^{\un f}+4F_{\un g\ov c}{}^{\un d}F^{\un g\ov c\un f}\big)-4G^{\ov b}{}_{\un f}{}^{\ov a}{}_{\un g}F^{\un e}{}_{\un h}{}^{\un f}F^{\un h\un d\un g}-2G_{\ov c\un f\ov d}{}^{\un e}F^{\un f\ov b\ov c}F^{\un d\ov d\ov a}-4G_{\ov c\un f\un g}{}^{\un d}F^{\un g\ov c\un e}F^{\un f\ov b\ov a}+\tfrac{2}{3}G_{\ov c}{}^{\un d}{}_{\ov d}{}^{\un e}F_{\un f}{}^{\ov b\ov a}F^{\un f\ov d\ov c}+2G_{\un f}{}^{\un e}F_{\un g}{}^{\un d\un f}F^{\un g\ov b\ov a}-2\tilde G_{\ov c\un f}{}^{\un d}{}_{\un g}F^{\un f\ov c\un e}F^{\un g\ov b\ov a}-4\tilde G_{\ov c}{}^{\un d}{}_{\un f\un g}F^{\un f\ov c\un e}F^{\un g\ov b\ov a}\big]%
+G_{\un d\un e}\big[F_{\un f\ov a}{}^{\un d}\big(F_{\un g\ov b}{}^{\un f}F^{\un g\ov b}{}_{\un h}F^{\un h\ov a\un e}+F_{\un g}{}^{\ov a\un e}F^{\un f}F^{\un g}-\tfrac{1}{4}G^{\un f}{}_{\un g}F^{\un g\ov a\un e}\big)+\tfrac{1}{4}F_{\un f}{}^{\un d}{}_{\un g}G^{\un g}{}_{\un h}F^{\un f\un e\un h}+2G_{\ov a\un f\un g}{}^{\un d}\tilde G^{\ov a\un e\un f\un g}-G_{\ov a\un f\un g}{}^{\un e}G^{\ov a\un f\un g\un d}+G_{\un f}{}^{\un e}\big(-\tfrac{1}{2}F^{\un d}F^{\un f}-\tfrac{1}{2}F_{\un g\ov a}{}^{\un d}F^{\un g\ov a\un f}\big)\big]$
\end{flushleft}

\section{The cubic Lagrangian}
\label{app:actions}

The complete cubic Lagrangian $\cR^{(3,0)}$ is given below as it results from the expansion of \eqref{fluxaction}, without the use of the identities \eqref{idsdouble}, so that the list is not minimal. It has $9688$ terms, distributed as in table \ref{tab:terms}. It is displayed in the factorized notation of appendix \ref{app:gs3}, with the bilinears \eqref{Gdefs}. The four terms with six derivatives, the highest number, are listed first, while the $277$ terms with no derivatives, products of eight fluxes, are the ones that survive on static backgrounds and determine the static potentials of section \ref{sec:s3}.

{\small
\paragraph*{Terms with 2 fluxes and 6 derivatives (4 terms).}\nopagebreak
\begin{flushleft}\scriptsize
$D_{\un a}D_{\ov a}D_{\ov b}F_{\un b\ov c\ov d}\big[-\tfrac{1}{2}D^{\un a}D^{\ov a}D^{\ov b}F^{\un b\ov c\ov d}+\tfrac{1}{2}D^{\un b}D^{\ov a}D^{\ov b}F^{\un a\ov c\ov d}\big]$\allowbreak\ 
$+\tfrac{1}{2}D_{\un a}D_{\ov a}D_{\ov b}F^{\un a}{}_{\ov c\ov d}D_{\un b}D^{\ov a}D^{\ov b}F^{\un b\ov c\ov d}$\allowbreak\ 
$+\tfrac{1}{2}D_{\ov a}D_{\ov b}D_{\ov c}F_{\un a\ov d\ov e}D^{\ov a}D^{\ov b}D^{\ov c}F^{\un a\ov d\ov e}$
\end{flushleft}

\paragraph*{Terms with 3 fluxes and 5 derivatives (123 terms).}\nopagebreak
\begin{flushleft}\scriptsize
$D_{\ov a}F_{\un a\ov b\ov c}\big[D_{\un b}F_{\un c}{}^{\ov a}{}_{\ov d}\big(-D^{\un b}D^{\un a}D^{\ov d}F^{\un c\ov b\ov c}+\tfrac{1}{2}D^{\un b}D^{\un c}D^{\ov d}F^{\un a\ov b\ov c}+D^{\un c}D^{\un a}D^{\ov d}F^{\un b\ov b\ov c}-\tfrac{1}{2}D^{\un c}D^{\un b}D^{\ov d}F^{\un a\ov b\ov c}\big)+D_{\un b}F_{\un c}{}^{\ov b}{}_{\ov d}\big(2D^{\un b}D^{\un a}D^{\ov a}F^{\un c\ov c\ov d}-D^{\un b}D^{\un c}D^{\ov a}F^{\un a\ov c\ov d}-2D^{\un c}D^{\un a}D^{\ov a}F^{\un b\ov c\ov d}+D^{\un c}D^{\un b}D^{\ov a}F^{\un a\ov c\ov d}\big)+D_{\un b}F_{\ov d}{}^{\un a}{}_{\un c}\big(-D^{\un b}D^{\ov a}D^{\ov d}F^{\un c\ov b\ov c}-D^{\un b}D^{\ov d}D^{\ov a}F^{\un c\ov b\ov c}+D^{\un c}D^{\ov a}D^{\ov d}F^{\un b\ov b\ov c}+D^{\un c}D^{\ov d}D^{\ov a}F^{\un b\ov b\ov c}\big)+D_{\ov d}F_{\un b}{}^{\ov c}{}_{\ov e}\big(D^{\ov a}D^{\un a}D^{\ov d}F^{\un b\ov b\ov e}-2D^{\ov a}D^{\un b}D^{\ov d}F^{\un a\ov b\ov e}-4D^{\un b}D^{\ov a}D^{\ov d}F^{\un a\ov b\ov e}-4D^{\un b}D^{\ov d}D^{\ov a}F^{\un a\ov b\ov e}\big)+D_{\un b}D^{\ov a}F_{\un c}{}^{\ov c}{}_{\ov d}\big(-4D^{\un b}D^{\un a}F^{\un c\ov b\ov d}+2D^{\un b}D^{\un c}F^{\un a\ov b\ov d}+4D^{\un c}D^{\un a}F^{\un b\ov b\ov d}-2D^{\un c}D^{\un b}F^{\un a\ov b\ov d}\big)+D_{\un b}D_{\ov d}F_{\un c}{}^{\ov b\ov c}\big(D^{\un b}D^{\un a}F^{\un c\ov a\ov d}-\tfrac{1}{2}D^{\un b}D^{\un c}F^{\un a\ov a\ov d}-D^{\un c}D^{\un a}F^{\un b\ov a\ov d}+\tfrac{1}{2}D^{\un c}D^{\un b}F^{\un a\ov a\ov d}\big)+D_{\ov d}D_{\ov e}F_{\un b}{}^{\ov b\ov c}\big(-D^{\ov d}D^{\un a}F^{\un b\ov a\ov e}+\tfrac{1}{2}D^{\ov d}D^{\un b}F^{\un a\ov a\ov e}-2D^{\un a}D^{\ov d}F^{\un b\ov a\ov e}+2D^{\un b}D^{\ov d}F^{\un a\ov a\ov e}\big)+D^{\ov b}F_{\un b\ov d\ov e}\big(-\tfrac{1}{2}D^{\ov a}D^{\un a}D^{\ov c}F^{\un b\ov d\ov e}+D^{\ov a}D^{\un b}D^{\ov c}F^{\un a\ov d\ov e}+2D^{\un b}D^{\ov a}D^{\ov c}F^{\un a\ov d\ov e}\big)+D_{\ov d}F_{\ov e}{}^{\un a}{}_{\un b}\big(D^{\ov a}D^{\ov d}D^{\ov e}F^{\un b\ov b\ov c}+D^{\ov d}D^{\ov a}D^{\ov e}F^{\un b\ov b\ov c}+D^{\ov d}D^{\ov e}D^{\ov a}F^{\un b\ov b\ov c}\big)+D^{\ov a}D_{\ov d}F_{\un b}{}^{\ov c}{}_{\ov e}\big(2D^{\ov d}D^{\un a}F^{\un b\ov b\ov e}-D^{\ov d}D^{\un b}F^{\un a\ov b\ov e}-7D^{\un b}D^{\ov d}F^{\un a\ov b\ov e}\big)+D_{\ov d}D^{\ov a}F_{\un b}{}^{\ov c}{}_{\ov e}\big(4D^{\ov d}D^{\un a}F^{\un b\ov b\ov e}-2D^{\ov d}D^{\un b}F^{\un a\ov b\ov e}-4D^{\un b}D^{\ov d}F^{\un a\ov b\ov e}\big)+D_{\un b}F^{\un b\ov a}{}_{\ov d}\big(D_{\un c}D^{\un a}D^{\ov d}F^{\un c\ov b\ov c}-\tfrac{1}{2}D_{\un c}D^{\un c}D^{\ov d}F^{\un a\ov b\ov c}\big)+D_{\un b}F^{\un b\ov b}{}_{\ov d}\big(-2D_{\un c}D^{\un a}D^{\ov a}F^{\un c\ov c\ov d}+D_{\un c}D^{\un c}D^{\ov a}F^{\un a\ov c\ov d}\big)+D_{\un b}F_{\ov d}{}^{\un a\un b}\big(D_{\un c}D^{\ov a}D^{\ov d}F^{\un c\ov b\ov c}+D_{\un c}D^{\ov d}D^{\ov a}F^{\un c\ov b\ov c}\big)+D^{\un a}D_{\ov d}F_{\un b}{}^{\ov c}{}_{\ov e}\big(-7D^{\ov a}D^{\ov d}F^{\un b\ov b\ov e}-4D^{\ov d}D^{\ov a}F^{\un b\ov b\ov e}\big)+D_{\un b}D^{\ov a}F^{\un b\ov c}{}_{\ov d}\big(4D_{\un c}D^{\un a}F^{\un c\ov b\ov d}-2D_{\un c}D^{\un c}F^{\un a\ov b\ov d}\big)+D_{\un b}D_{\ov d}F^{\un b\ov b\ov c}\big(-D_{\un c}D^{\un a}F^{\un c\ov a\ov d}+\tfrac{1}{2}D_{\un c}D^{\un c}F^{\un a\ov a\ov d}\big)+2D^{\ov c}F_{\un b\ov d\ov e}D^{\un a}D^{\ov a}D^{\ov b}F^{\un b\ov d\ov e}+\tfrac{7}{2}D^{\ov a}D^{\ov b}F_{\un b\ov d\ov e}D^{\un b}D^{\ov c}F^{\un a\ov d\ov e}+\tfrac{7}{2}D^{\ov a}D^{\ov c}F_{\un b\ov d\ov e}D^{\un a}D^{\ov b}F^{\un b\ov d\ov e}\big]$\allowbreak\ 
$+F_{\un a\ov a\ov b}\big[D_{\un b}D^{\ov b}F_{\un c\ov c\ov d}\big(-D^{\un b}D^{\un a}D^{\ov a}F^{\un c\ov c\ov d}+\tfrac{1}{2}D^{\un b}D^{\un c}D^{\ov a}F^{\un a\ov c\ov d}+D^{\un c}D^{\un a}D^{\ov a}F^{\un b\ov c\ov d}-\tfrac{1}{2}D^{\un c}D^{\un b}D^{\ov a}F^{\un a\ov c\ov d}\big)+D_{\un b}D_{\ov c}F_{\un c}{}^{\ov a}{}_{\ov d}\big(2D^{\un b}D^{\un a}D^{\ov c}F^{\un c\ov b\ov d}-D^{\un b}D^{\un c}D^{\ov c}F^{\un a\ov b\ov d}-2D^{\un c}D^{\un a}D^{\ov c}F^{\un b\ov b\ov d}+D^{\un c}D^{\un b}D^{\ov c}F^{\un a\ov b\ov d}\big)+D_{\un b}D_{\ov c}F_{\un c}{}^{\ov b}{}_{\ov d}\big(-2D^{\un b}D^{\ov c}D^{\un a}F^{\un c\ov a\ov d}+D^{\un b}D^{\ov c}D^{\un c}F^{\un a\ov a\ov d}+2D^{\un c}D^{\ov c}D^{\un a}F^{\un b\ov a\ov d}-D^{\un c}D^{\ov c}D^{\un b}F^{\un a\ov a\ov d}\big)+D_{\ov c}D^{\ov b}F_{\un b\ov d\ov e}\big(D^{\ov c}D^{\un a}D^{\ov a}F^{\un b\ov d\ov e}-\tfrac{1}{2}D^{\ov c}D^{\un b}D^{\ov a}F^{\un a\ov d\ov e}+2D^{\un a}D^{\ov c}D^{\ov a}F^{\un b\ov d\ov e}\big)+D_{\ov c}D_{\ov d}F_{\un b}{}^{\ov a}{}_{\ov e}\big(-2D^{\ov c}D^{\un a}D^{\ov d}F^{\un b\ov b\ov e}+D^{\ov c}D^{\un b}D^{\ov d}F^{\un a\ov b\ov e}-4D^{\un a}D^{\ov c}D^{\ov d}F^{\un b\ov b\ov e}\big)+D_{\ov c}D_{\ov d}F_{\un b}{}^{\ov b}{}_{\ov e}\big(2D^{\ov c}D^{\ov d}D^{\un a}F^{\un b\ov a\ov e}-D^{\ov c}D^{\ov d}D^{\un b}F^{\un a\ov a\ov e}-4D^{\un b}D^{\ov c}D^{\ov d}F^{\un a\ov a\ov e}\big)+D_{\un b}D^{\ov b}F^{\un b}{}_{\ov c\ov d}\big(D_{\un c}D^{\un a}D^{\ov a}F^{\un c\ov c\ov d}-\tfrac{1}{2}D_{\un c}D^{\un c}D^{\ov a}F^{\un a\ov c\ov d}\big)+D_{\un b}D_{\ov c}F^{\un b\ov a}{}_{\ov d}\big(-2D_{\un c}D^{\un a}D^{\ov c}F^{\un c\ov b\ov d}+D_{\un c}D^{\un c}D^{\ov c}F^{\un a\ov b\ov d}\big)+D_{\un b}D_{\ov c}F^{\un b\ov b}{}_{\ov d}\big(2D_{\un c}D^{\ov c}D^{\un a}F^{\un c\ov a\ov d}-D_{\un c}D^{\ov c}D^{\un c}F^{\un a\ov a\ov d}\big)+D_{\un b}D_{\ov c}F_{\ov d}{}^{\un a}{}_{\un c}\big(-D^{\un b}D^{\ov c}D^{\ov d}F^{\un c\ov a\ov b}+D^{\un c}D^{\ov c}D^{\ov d}F^{\un b\ov a\ov b}\big)-2D^{\ov a}D_{\ov c}F_{\un b\ov d\ov e}D^{\un a}D^{\ov b}D^{\ov c}F^{\un b\ov d\ov e}-2D^{\ov b}D_{\ov c}F_{\un b\ov d\ov e}D^{\un b}D^{\ov a}D^{\ov c}F^{\un a\ov d\ov e}+D_{\un b}D_{\ov c}F_{\ov d}{}^{\un a\un b}D_{\un c}D^{\ov c}D^{\ov d}F^{\un c\ov a\ov b}+2D_{\ov c}D^{\ov a}F_{\un b\ov d\ov e}D^{\un b}D^{\ov c}D^{\ov b}F^{\un a\ov d\ov e}+D_{\ov c}D_{\ov d}F_{\ov e}{}^{\un a}{}_{\un b}D^{\ov c}D^{\ov d}D^{\ov e}F^{\un b\ov a\ov b}\big]$\allowbreak\ 
$+D_{\un a}F_{\un b\ov a\ov b}\big[D_{\un c}D_{\ov c}F^{\un a\ov b}{}_{\ov d}\big(2D^{\ov c}D^{\un b}F^{\un c\ov a\ov d}-D^{\ov c}D^{\un c}F^{\un b\ov a\ov d}+8D^{\un b}D^{\ov c}F^{\un c\ov a\ov d}-7D^{\un c}D^{\ov c}F^{\un b\ov a\ov d}\big)+D^{\un a}D_{\ov c}F_{\un c}{}^{\ov b}{}_{\ov d}\big(-2D^{\ov c}D^{\un b}F^{\un c\ov a\ov d}+D^{\ov c}D^{\un c}F^{\un b\ov a\ov d}+5D^{\un c}D^{\ov c}F^{\un b\ov a\ov d}\big)+D_{\ov c}F_{\ov d}{}^{\un b}{}_{\un c}\big(-D^{\un a}D^{\ov c}D^{\ov d}F^{\un c\ov a\ov b}+D^{\un c}D^{\ov c}D^{\ov d}F^{\un a\ov a\ov b}\big)+D^{\un b}D^{\ov a}F_{\un c\ov c\ov d}\big(-2D^{\un a}D^{\ov b}F^{\un c\ov c\ov d}+3D^{\un c}D^{\ov b}F^{\un a\ov c\ov d}\big)+D_{\un c}D_{\ov c}F^{\un c\ov a}{}_{\ov d}\big(-D^{\un a}D^{\ov c}F^{\un b\ov b\ov d}+2D^{\un b}D^{\ov c}F^{\un a\ov b\ov d}\big)+D_{\un c}D_{\ov c}F^{\un c\ov b}{}_{\ov d}\big(-D^{\ov c}D^{\un a}F^{\un b\ov a\ov d}+2D^{\ov c}D^{\un b}F^{\un a\ov a\ov d}\big)-D_{\ov c}F_{\ov d}{}^{\un a\un b}D_{\un c}D^{\ov c}D^{\ov d}F^{\un c\ov a\ov b}-2D^{\ov a}D_{\ov c}F^{\un a}{}_{\ov d\ov e}D^{\ov b}D^{\ov c}F^{\un b\ov d\ov e}-2D^{\un a}D^{\ov a}F_{\un c\ov c\ov d}D^{\un c}D^{\ov b}F^{\un b\ov c\ov d}+4D^{\un a}D_{\ov c}F_{\un c}{}^{\ov a}{}_{\ov d}D^{\un b}D^{\ov c}F^{\un c\ov b\ov d}-2D_{\un c}D^{\ov a}F^{\un b}{}_{\ov c\ov d}D^{\un c}D^{\ov b}F^{\un a\ov c\ov d}+\tfrac{7}{2}D_{\ov c}D^{\ov a}F^{\un b}{}_{\ov d\ov e}D^{\ov c}D^{\ov b}F^{\un a\ov d\ov e}+10D_{\ov c}D_{\ov d}F^{\un a\ov b}{}_{\ov e}D^{\ov c}D^{\ov d}F^{\un b\ov a\ov e}\big]$\allowbreak\ 
$+F_{\ov a\un a\un b}\big[D_{\un c}D_{\ov b}F^{\un a}{}_{\ov c\ov d}\big(D^{\un b}D^{\ov a}D^{\ov b}F^{\un c\ov c\ov d}+D^{\un b}D^{\ov b}D^{\ov a}F^{\un c\ov c\ov d}-D^{\un c}D^{\ov a}D^{\ov b}F^{\un b\ov c\ov d}-D^{\un c}D^{\ov b}D^{\ov a}F^{\un b\ov c\ov d}\big)+D^{\un b}D_{\ov b}F^{\un a}{}_{\ov c\ov d}\big(D_{\un c}D^{\ov a}D^{\ov b}F^{\un c\ov c\ov d}+D_{\un c}D^{\ov b}D^{\ov a}F^{\un c\ov c\ov d}\big)+D_{\ov b}D_{\ov c}F^{\un a}{}_{\ov d\ov e}\big(D^{\ov b}D^{\ov a}D^{\ov c}F^{\un b\ov d\ov e}+D^{\ov b}D^{\ov c}D^{\ov a}F^{\un b\ov d\ov e}\big)-\tfrac{3}{2}D_{\ov b}D_{\ov c}F^{\un b}{}_{\ov d\ov e}D^{\ov a}D^{\ov b}D^{\ov c}F^{\un a\ov d\ov e}\big]$\allowbreak\ 
$+D_{\ov a}D_{\ov b}F_{\un a\ov c\ov d}\big[\tfrac{1}{2}F^{\un a}{}_{\un b\un c}D^{\un b}D^{\ov a}D^{\ov b}F^{\un c\ov c\ov d}-\tfrac{1}{2}D^{\un a}D^{\ov a}D^{\ov b}F_{\un b}{}^{\ov c\ov d}F^{\un b}-\tfrac{3}{2}D_{\un b}D^{\ov a}D^{\ov b}F^{\un b\ov c\ov d}F^{\un a}\big]$
\end{flushleft}

\paragraph*{Terms with 4 fluxes and 4 derivatives (1231 terms).}\nopagebreak
\begin{flushleft}\scriptsize
$D_{\ov a}F_{\un a\ov b\ov c}\big[F_{\un b\ov d\ov e}\big(D^{\un b}F_{\un c}{}^{\ov c\ov d}\{D^{\ov a}D^{\un a}F^{\un c\ov b\ov e}-2D^{\ov a}D^{\un c}F^{\un a\ov b\ov e}-9D^{\un c}D^{\ov a}F^{\un a\ov b\ov e}\}+D_{\un c}F^{\un b\ov c\ov d}\{-\tfrac{1}{2}D^{\ov a}D^{\un a}F^{\un c\ov b\ov e}+D^{\ov a}D^{\un c}F^{\un a\ov b\ov e}+3D^{\un c}D^{\ov a}F^{\un a\ov b\ov e}\}+D^{\un b}F_{\un c}{}^{\ov b\ov c}\{-D^{\un a}D^{\ov a}F^{\un c\ov d\ov e}+D^{\un c}D^{\ov a}F^{\un a\ov d\ov e}\}+D_{\un c}F^{\ov d\un a\un b}\{-\tfrac{5}{2}D^{\ov a}D^{\ov e}F^{\un c\ov b\ov c}-2D^{\ov e}D^{\ov a}F^{\un c\ov b\ov c}\}+D_{\un c}F^{\un b\ov a\ov e}\{\tfrac{5}{2}D^{\un a}D^{\ov d}F^{\un c\ov b\ov c}-D^{\un c}D^{\ov d}F^{\un a\ov b\ov c}\}+D_{\un c}F^{\un b\ov b\ov c}\{\tfrac{1}{4}D^{\un a}D^{\ov a}F^{\un c\ov d\ov e}-\tfrac{1}{4}D^{\un c}D^{\ov a}F^{\un a\ov d\ov e}\}+D^{\un a}D^{\ov a}F_{\un c}{}^{\ov c\ov d}\{12D^{\un b}F^{\un c\ov b\ov e}-6D^{\un c}F^{\un b\ov b\ov e}\}+\tfrac{7}{2}D^{\ov a}F^{\ov b\un b}{}_{\un c}D^{\un c}D^{\ov c}F^{\un a\ov d\ov e}+\tfrac{7}{2}D^{\ov a}F^{\ov c\un b}{}_{\un c}D^{\un a}D^{\ov b}F^{\un c\ov d\ov e}-6D^{\ov c}F^{\un b\ov e}{}_{\ov f}D^{\ov a}D^{\ov b}F^{\un a\ov d\ov f}-6D^{\ov e}F^{\un b\ov c}{}_{\ov f}D^{\ov a}D^{\ov d}F^{\un a\ov b\ov f}-\tfrac{1}{2}D^{\un a}F^{\un b\ov a\ov e}D_{\un c}D^{\ov d}F^{\un c\ov b\ov c}-\tfrac{1}{4}D^{\un a}F^{\un b\ov b\ov c}D_{\un c}D^{\ov a}F^{\un c\ov d\ov e}+2D^{\un a}F^{\un b\ov b\ov e}D_{\un c}D^{\ov a}F^{\un c\ov c\ov d}+3D^{\un b}F^{\ov d\un a}{}_{\un c}D^{\ov a}D^{\ov e}F^{\un c\ov b\ov c}-2D^{\un b}F^{\ov e\un a}{}_{\un c}D^{\ov d}D^{\ov a}F^{\un c\ov b\ov c}+\tfrac{1}{2}D^{\un b}F^{\un a\ov a\ov d}D_{\un c}D^{\ov e}F^{\un c\ov b\ov c}+2D^{\un b}F^{\un a\ov c\ov d}D_{\un c}D^{\ov a}F^{\un c\ov b\ov e}-\tfrac{3}{8}D^{\un b}F^{\un a\ov d\ov e}D_{\un c}D^{\ov a}F^{\un c\ov b\ov c}+4D^{\un b}F_{\un c}{}^{\ov a\ov d}D^{\un a}D^{\ov e}F^{\un c\ov b\ov c}+\tfrac{5}{2}D^{\un b}F_{\un c}{}^{\ov a\ov e}D^{\un c}D^{\ov d}F^{\un a\ov b\ov c}-\tfrac{1}{8}D^{\un b}F_{\un c}{}^{\ov d\ov e}D^{\un a}D^{\ov a}F^{\un c\ov b\ov c}-\tfrac{3}{8}D_{\un c}F^{\un c\ov d\ov e}D^{\un a}D^{\ov a}F^{\un b\ov b\ov c}-\tfrac{1}{4}D_{\ov f}F^{\un b\ov b\ov c}D^{\ov f}D^{\ov a}F^{\un a\ov d\ov e}\big)+D_{\un b}F_{\un c}{}^{\ov b}{}_{\ov d}\big(F^{\ov a\un a}{}_{\un d}\{D^{\un b}D^{\un c}F^{\un d\ov c\ov d}-D^{\un c}D^{\un b}F^{\un d\ov c\ov d}\}+F^{\un a\ov a}{}_{\ov e}\{-2D^{\un b}D^{\ov e}F^{\un c\ov c\ov d}+2D^{\un c}D^{\ov e}F^{\un b\ov c\ov d}\}+F^{\un a\un b}{}_{\un d}\{D^{\ov a}D^{\un c}F^{\un d\ov c\ov d}-\tfrac{1}{2}D^{\ov a}D^{\un d}F^{\un c\ov c\ov d}\}+F^{\un b\un c}{}_{\un d}\{-D^{\un a}D^{\ov a}F^{\un d\ov c\ov d}+\tfrac{1}{2}D^{\un d}D^{\ov a}F^{\un a\ov c\ov d}\}+D^{\ov a}F^{\un a\ov c}{}_{\ov e}\{D^{\un b}F^{\un c\ov d\ov e}-D^{\un c}F^{\un b\ov d\ov e}\}+D^{\ov a}F^{\un a\ov d}{}_{\ov e}\{-D^{\un b}F^{\un c\ov c\ov e}+D^{\un c}F^{\un b\ov c\ov e}\}+D^{\ov a}F^{\un b\ov c}{}_{\ov e}\{-\tfrac{11}{2}D^{\un a}F^{\un c\ov d\ov e}+13D^{\un c}F^{\un a\ov d\ov e}\}+D^{\ov a}F_{\un d}{}^{\ov c\ov d}\{-D^{\un b}F^{\un a\un c\un d}+D^{\un c}F^{\un a\un b\un d}\}+D^{\un a}F_{\un d}{}^{\ov c\ov d}\{-2D^{\un b}F^{\ov a\un c\un d}+2D^{\un c}F^{\ov a\un b\un d}\}+D_{\ov e}F^{\un a\ov c\ov d}\{2D^{\un b}F^{\un c\ov a\ov e}-2D^{\un c}F^{\un b\ov a\ov e}\}+F^{\un a}\{\tfrac{3}{2}D^{\ov a}D^{\un b}F^{\un c\ov c\ov d}-3D^{\ov a}D^{\un c}F^{\un b\ov c\ov d}\}+2F^{\ov a\un b}{}_{\un d}D^{\un c}D^{\un a}F^{\un d\ov c\ov d}-4F^{\un a\un b\un c}D_{\un d}D^{\ov a}F^{\un d\ov c\ov d}-11D^{\ov a}F^{\un b\ov d}{}_{\ov e}D^{\un a}F^{\un c\ov c\ov e}-2D^{\ov a}F^{\un c\ov c}{}_{\ov e}D^{\un b}F^{\un a\ov d\ov e}+6D^{\ov a}F_{\ov e}{}^{\un a\un c}D^{\ov e}F^{\un b\ov c\ov d}+2D^{\un a}F^{\ov a\un b}{}_{\un d}D^{\un c}F^{\un d\ov c\ov d}-2D^{\un a}F^{\ov a\un c}{}_{\un d}D^{\un b}F^{\un d\ov c\ov d}-\tfrac{1}{2}D^{\un b}D^{\ov a}F^{\un a\ov c\ov d}F^{\un c}\big)+F_{\un b}\big(D^{\un a}F_{\un c}{}^{\ov b}{}_{\ov d}\{\tfrac{1}{2}D^{\ov a}D^{\un b}F^{\un c\ov c\ov d}-D^{\ov a}D^{\un c}F^{\un b\ov c\ov d}-3D^{\un c}D^{\ov a}F^{\un b\ov c\ov d}\}+D^{\ov a}F_{\un c}{}^{\ov c}{}_{\ov d}\{-2D^{\un c}D^{\un a}F^{\un b\ov b\ov d}+D^{\un c}D^{\un b}F^{\un a\ov b\ov d}\}+D^{\un a}F_{\un c}{}^{\ov a}{}_{\ov d}\{-\tfrac{1}{4}D^{\un b}D^{\ov d}F^{\un c\ov b\ov c}+D^{\un c}D^{\ov d}F^{\un b\ov b\ov c}\}+D_{\un c}F^{\un b\ov a}{}_{\ov d}\{-D^{\un a}D^{\ov d}F^{\un c\ov b\ov c}+\tfrac{1}{4}D^{\un c}D^{\ov d}F^{\un a\ov b\ov c}\}+D_{\un c}F^{\un c\ov a}{}_{\ov d}\{-\tfrac{3}{2}D^{\un a}D^{\ov d}F^{\un b\ov b\ov c}+\tfrac{3}{4}D^{\un b}D^{\ov d}F^{\un a\ov b\ov c}\}+D_{\un c}F^{\un c\ov b}{}_{\ov d}\{3D^{\un a}D^{\ov a}F^{\un b\ov c\ov d}-\tfrac{3}{2}D^{\un b}D^{\ov a}F^{\un a\ov c\ov d}\}+D_{\un c}F_{\ov d}{}^{\un a\un b}\{-\tfrac{1}{2}D^{\ov a}D^{\ov d}F^{\un c\ov b\ov c}-\tfrac{1}{2}D^{\ov d}D^{\ov a}F^{\un c\ov b\ov c}\}+D_{\un c}F_{\ov d}{}^{\un a\un c}\{-\tfrac{3}{2}D^{\ov a}D^{\ov d}F^{\un b\ov b\ov c}-\tfrac{3}{2}D^{\ov d}D^{\ov a}F^{\un b\ov b\ov c}\}+D_{\ov d}F_{\un c}{}^{\ov b\ov c}\{\tfrac{1}{2}D^{\un c}D^{\un a}F^{\un b\ov a\ov d}-\tfrac{1}{4}D^{\un c}D^{\un b}F^{\un a\ov a\ov d}\}+D^{\un a}D^{\ov a}F_{\un c}{}^{\ov b}{}_{\ov d}\{D^{\un b}F^{\un c\ov c\ov d}-3D^{\un c}F^{\un b\ov c\ov d}\}+D_{\un c}D^{\ov a}F^{\un c\ov c}{}_{\ov d}\{-6D^{\un a}F^{\un b\ov b\ov d}+3D^{\un b}F^{\un a\ov b\ov d}\}+D_{\un c}D_{\ov d}F^{\un c\ov b\ov c}\{\tfrac{3}{2}D^{\un a}F^{\un b\ov a\ov d}-\tfrac{3}{4}D^{\un b}F^{\un a\ov a\ov d}\}-\tfrac{1}{2}D^{\un a}F_{\un c}{}^{\ov c}{}_{\ov d}D^{\un b}D^{\ov a}F^{\un c\ov b\ov d}+\tfrac{1}{4}D^{\un b}F_{\un c}{}^{\ov a}{}_{\ov d}D^{\un a}D^{\ov d}F^{\un c\ov b\ov c}-\tfrac{1}{4}D_{\un c}F^{\un a\ov a}{}_{\ov d}D^{\un c}D^{\ov d}F^{\un b\ov b\ov c}+D_{\un c}F^{\un a\ov b}{}_{\ov d}D^{\un c}D^{\ov a}F^{\un b\ov c\ov d}\big)+D_{\ov d}F_{\un b}{}^{\ov b\ov c}\big(F^{\un a}{}_{\un c\un d}\{\tfrac{1}{2}D^{\un c}D^{\un b}F^{\un d\ov a\ov d}-\tfrac{1}{4}D^{\un c}D^{\un d}F^{\un b\ov a\ov d}\}+D^{\ov d}F_{\ov e}{}^{\un a}{}_{\un c}\{D^{\ov a}F^{\ov e\un b\un c}+D^{\ov e}F^{\ov a\un b\un c}\}+D^{\un a}F_{\un c}{}^{\ov a}{}_{\ov e}\{3D^{\un b}F^{\un c\ov d\ov e}-\tfrac{11}{2}D^{\un c}F^{\un b\ov d\ov e}\}+D^{\un a}F_{\un c}{}^{\ov d}{}_{\ov e}\{-D^{\un b}F^{\un c\ov a\ov e}+3D^{\un c}F^{\un b\ov a\ov e}\}+D_{\un c}F^{\ov a\un b}{}_{\un d}\{-D^{\un c}F^{\ov d\un a\un d}+D^{\un d}F^{\ov d\un a\un c}\}+D_{\un c}F^{\un a\un b}{}_{\un d}\{-\tfrac{1}{2}D^{\un c}F^{\un d\ov a\ov d}+\tfrac{1}{2}D^{\un d}F^{\un c\ov a\ov d}\}+F^{\un a}\{-\tfrac{3}{2}D_{\un c}D^{\un b}F^{\un c\ov a\ov d}+\tfrac{3}{4}D_{\un c}D^{\un c}F^{\un b\ov a\ov d}\}-\tfrac{1}{4}D^{\ov a}F^{\un a}{}_{\ov e\ov f}D^{\ov d}F^{\un b\ov e\ov f}+\tfrac{1}{2}D^{\ov a}F^{\un b}{}_{\ov e\ov f}D^{\ov d}F^{\un a\ov e\ov f}-\tfrac{1}{2}D^{\un b}F^{\un a\ov a}{}_{\ov e}D_{\un c}F^{\un c\ov d\ov e}+D^{\un b}F^{\un a\ov d}{}_{\ov e}D_{\un c}F^{\un c\ov a\ov e}+D_{\un c}F^{\ov a\un b\un c}D_{\un d}F^{\ov d\un a\un d}+\tfrac{3}{2}D_{\un c}F^{\un a\ov a}{}_{\ov e}D^{\un c}F^{\un b\ov d\ov e}-D_{\un c}F^{\un a\ov d}{}_{\ov e}D^{\un c}F^{\un b\ov a\ov e}+\tfrac{1}{2}D_{\un c}F^{\un a\un b\un c}D_{\un d}F^{\un d\ov a\ov d}+D_{\ov e}F^{\ov a\un b}{}_{\un c}D^{\ov e}F^{\ov d\un a\un c}\big)+D_{\un b}D_{\ov d}F_{\un c}{}^{\ov b\ov c}\big(F^{\ov a\un c}{}_{\un d}\{-2D^{\un b}F^{\ov d\un a\un d}+2D^{\un d}F^{\ov d\un a\un b}\}-2F^{\ov a\un b\un c}D_{\un d}F^{\ov d\un a\un d}-F^{\un a\un b\un c}D_{\un d}F^{\un d\ov a\ov d}-\tfrac{1}{2}F^{\un a\un b}{}_{\un d}D^{\un d}F^{\un c\ov a\ov d}+\tfrac{3}{2}F^{\un a\un c}{}_{\un d}D^{\un d}F^{\un b\ov a\ov d}+\tfrac{1}{4}F^{\un b\un c}{}_{\un d}D^{\un d}F^{\un a\ov a\ov d}+\tfrac{1}{2}G^{\un a\ov d\ov a\un b\un c}-2G^{\un b\ov d\ov a\un c\un a}+\tfrac{3}{2}G^{\un c\ov a\ov d\un a\un b}+\tfrac{5}{2}G^{\un a\ov a\un b\ov d\un c}-4G^{\un a\ov a\un c\ov d\un b}+3G^{\un a\ov d\un b\ov a\un c}-2G^{\un a\ov d\un c\ov a\un b}-G^{\un b\ov a\un a\ov d\un c}-2G^{\un b\ov a\un c\ov d\un a}-2G^{\un b\ov d\un a\ov a\un c}+G^{\un b\ov d\un c\ov a\un a}+\tfrac{5}{2}G^{\un c\ov a\un a\ov d\un b}+2G^{\un c\ov a\un b\ov d\un a}+3G^{\un c\ov d\un a\ov a\un b}-G^{\un c\ov d\un b\ov a\un a}\big)+F_{\ov d\un b\un c}\big(D^{\ov d}F^{\un b\ov b}{}_{\ov e}\{11D^{\un a}D^{\ov a}F^{\un c\ov c\ov e}-\tfrac{3}{2}D^{\un c}D^{\ov a}F^{\un a\ov c\ov e}\}+D^{\ov d}F_{\ov e}{}^{\un a\un b}\{-\tfrac{5}{2}D^{\ov a}D^{\ov e}F^{\un c\ov b\ov c}-\tfrac{3}{2}D^{\ov e}D^{\ov a}F^{\un c\ov b\ov c}\}+D^{\un c}F^{\un b\ov b\ov c}\{-D_{\un d}D^{\un a}F^{\un d\ov a\ov d}+\tfrac{1}{2}D_{\un d}D^{\un d}F^{\un a\ov a\ov d}\}+D_{\ov e}F^{\ov d\un a\un c}\{D^{\ov a}D^{\ov e}F^{\un b\ov b\ov c}+2D^{\ov e}D^{\ov a}F^{\un b\ov b\ov c}\}+D_{\un d}D^{\ov a}F^{\un b\ov b\ov c}\{2D^{\un c}F^{\ov d\un a\un d}-2D^{\un d}F^{\ov d\un a\un c}\}+D_{\un d}D^{\un a}F^{\un b\ov b\ov c}\{D^{\un c}F^{\un d\ov a\ov d}-D^{\un d}F^{\un c\ov a\ov d}\}+D^{\ov d}F^{\un c\ov c}{}_{\ov e}D^{\ov a}D^{\un a}F^{\un b\ov b\ov e}-D^{\un b}F^{\un a\ov b}{}_{\ov e}D^{\ov a}D^{\ov d}F^{\un c\ov c\ov e}-\tfrac{3}{4}D^{\un c}F^{\un a\ov a}{}_{\ov e}D^{\ov d}D^{\ov e}F^{\un b\ov b\ov c}+3D^{\un c}F^{\un a\ov b}{}_{\ov e}D^{\ov d}D^{\ov a}F^{\un b\ov c\ov e}+2D_{\un d}F^{\ov d\un a\un d}D^{\un c}D^{\ov a}F^{\un b\ov b\ov c}+D_{\un d}F^{\un d\ov a\ov d}D^{\un c}D^{\un a}F^{\un b\ov b\ov c}\big)+D_{\un b}F_{\un c}{}^{\ov c}{}_{\ov d}\big(F^{\ov a\un b\un c}\{-4D_{\un d}D^{\un a}F^{\un d\ov b\ov d}+2D_{\un d}D^{\un d}F^{\un a\ov b\ov d}\}+F^{\un a\ov b}{}_{\ov e}\{-3D^{\un b}D^{\ov a}F^{\un c\ov d\ov e}+3D^{\un c}D^{\ov a}F^{\un b\ov d\ov e}\}+F^{\un a\un b}{}_{\un d}\{-3D^{\un c}D^{\ov a}F^{\un d\ov b\ov d}+\tfrac{3}{2}D^{\un d}D^{\ov a}F^{\un c\ov b\ov d}\}+D_{\un d}F^{\un d\ov b\ov d}\{2D^{\un a}F^{\ov a\un b\un c}-2D^{\un b}F^{\ov a\un a\un c}\}+F^{\un a}\{\tfrac{3}{2}D^{\un b}D^{\ov a}F^{\un c\ov b\ov d}-3D^{\un c}D^{\ov a}F^{\un b\ov b\ov d}\}-\tfrac{31}{2}D^{\ov a}F^{\un b\ov d}{}_{\ov e}D^{\un c}F^{\un a\ov b\ov e}+\tfrac{9}{2}D^{\ov a}F^{\un c\ov d}{}_{\ov e}D^{\un b}F^{\un a\ov b\ov e}-4D^{\un b}F^{\un a\ov a}{}_{\ov e}D^{\ov e}F^{\un c\ov b\ov d}+9D^{\un c}F^{\un a\ov a}{}_{\ov e}D^{\ov e}F^{\un b\ov b\ov d}\big)+D^{\ov b}F_{\un b\ov d\ov e}\big(D^{\ov c}F_{\un c}{}^{\ov d\ov e}\{\tfrac{1}{2}D^{\ov a}F^{\un a\un b\un c}+2D^{\un a}F^{\ov a\un b\un c}-2D^{\un b}F^{\ov a\un a\un c}\}+F^{\ov a\un a}{}_{\un c}\{-\tfrac{7}{2}D^{\un b}D^{\ov c}F^{\un c\ov d\ov e}+\tfrac{3}{4}D^{\un c}D^{\ov c}F^{\un b\ov d\ov e}\}+F^{\ov c\un a}{}_{\un c}\{-D^{\ov a}D^{\un b}F^{\un c\ov d\ov e}-2D^{\un b}D^{\ov a}F^{\un c\ov d\ov e}\}+D^{\ov a}F_{\un c}{}^{\ov d\ov e}\{\tfrac{5}{2}D^{\un a}F^{\ov c\un b\un c}-3D^{\un b}F^{\ov c\un a\un c}\}+2F^{\un a\ov a}{}_{\ov f}D^{\ov f}D^{\ov c}F^{\un b\ov d\ov e}-3D^{\ov a}F^{\ov c\un a}{}_{\un c}D^{\un b}F^{\un c\ov d\ov e}+\tfrac{5}{2}D^{\ov a}F^{\ov c\un b}{}_{\un c}D^{\un a}F^{\un c\ov d\ov e}+6D^{\ov a}F^{\un a\ov e}{}_{\ov f}D^{\ov c}F^{\un b\ov d\ov f}\big)+D_{\un b}F_{\un c}{}^{\ov a}{}_{\ov d}\big(F^{\un a\ov b}{}_{\ov e}\{-2D^{\un b}D^{\ov d}F^{\un c\ov c\ov e}+2D^{\un c}D^{\ov d}F^{\un b\ov c\ov e}\}+F^{\un b\un c}{}_{\un d}\{\tfrac{1}{2}D^{\un a}D^{\ov d}F^{\un d\ov b\ov c}-\tfrac{1}{4}D^{\un d}D^{\ov d}F^{\un a\ov b\ov c}\}+D^{\ov d}F^{\un b\ov c}{}_{\ov e}\{12D^{\un a}F^{\un c\ov b\ov e}-7D^{\un c}F^{\un a\ov b\ov e}\}+D^{\un a}F_{\un d}{}^{\ov b\ov c}\{D^{\un b}F^{\ov d\un c\un d}-D^{\un c}F^{\ov d\un b\un d}\}+D_{\ov e}F^{\un a\ov b\ov c}\{-\tfrac{1}{2}D^{\un b}F^{\un c\ov d\ov e}+\tfrac{1}{2}D^{\un c}F^{\un b\ov d\ov e}\}+F^{\un a\un b\un c}D_{\un d}D^{\ov d}F^{\un d\ov b\ov c}-D^{\un a}F^{\ov d\un b}{}_{\un d}D^{\un c}F^{\un d\ov b\ov c}+D^{\un a}F^{\ov d\un c}{}_{\un d}D^{\un b}F^{\un d\ov b\ov c}\big)+D_{\ov d}D_{\ov e}F_{\un b}{}^{\ov b\ov c}\big(\tfrac{7}{2}F^{\ov a\un b}{}_{\un c}D^{\ov d}F^{\ov e\un a\un c}-3G^{\ov d\ov a\un a\ov e\un b}+6G^{\ov d\ov a\un b\ov e\un a}+6G^{\ov d\ov e\un a\ov a\un b}-3G^{\ov d\ov e\un b\ov a\un a}+4\tilde G^{\ov a\ov e\un b\ov d\un a}+2\tilde G^{\ov e\ov a\un a\ov d\un b}-\tfrac{7}{2}G^{\un a\ov e\ov a\ov d\un b}+\tfrac{3}{2}G^{\un b\ov a\ov e\ov d\un a}-2G^{\un b\ov d\ov a\ov e\un a}-2G^{\un a\ov d\un b\ov e\ov a}-4G^{\un b\ov d\un a\ov a\ov e}-2G^{\un b\ov e\un a\ov a\ov d}\big)+D_{\un b}F^{\un b\ov b}{}_{\ov d}\big(-F^{\ov a\un a}{}_{\un c}D_{\un d}D^{\un d}F^{\un c\ov c\ov d}-2F^{\ov a}{}_{\un c\un d}D^{\un d}D^{\un a}F^{\un c\ov c\ov d}+2F^{\un a\ov a}{}_{\ov e}D_{\un c}D^{\ov e}F^{\un c\ov c\ov d}-D^{\ov a}F^{\un a\ov c}{}_{\ov e}D_{\un c}F^{\un c\ov d\ov e}+D^{\ov a}F^{\un a\ov d}{}_{\ov e}D_{\un c}F^{\un c\ov c\ov e}-D^{\ov a}F_{\un c}{}^{\ov c\ov d}D_{\un d}F^{\un a\un c\un d}-D^{\ov a}F_{\un c}{}^{\ov c}{}_{\ov e}D^{\un a}F^{\un c\ov d\ov e}-D^{\ov a}F_{\un c}{}^{\ov d}{}_{\ov e}D^{\un a}F^{\un c\ov c\ov e}+D^{\un a}F_{\un c}{}^{\ov a}{}_{\ov e}D^{\ov e}F^{\un c\ov c\ov d}-2D^{\un a}F_{\un c}{}^{\ov c\ov d}D_{\un d}F^{\ov a\un c\un d}-2D_{\un c}F^{\un c\ov a}{}_{\ov e}D^{\ov e}F^{\un a\ov c\ov d}\big)+D_{\un b}F_{\un c}{}^{\ov b\ov c}\big(D^{\ov a}F^{\un c}{}_{\ov d\ov e}\{\tfrac{5}{4}D^{\un a}F^{\un b\ov d\ov e}-\tfrac{1}{16}D^{\un b}F^{\un a\ov d\ov e}\}+D^{\ov a}F_{\ov d}{}^{\un c}{}_{\un d}\{-D^{\un b}F^{\ov d\un a\un d}+D^{\un d}F^{\ov d\un a\un b}\}+D_{\un d}F^{\un d\ov a}{}_{\ov d}\{-D^{\un a}F^{\ov d\un b\un c}+D^{\un b}F^{\ov d\un a\un c}\}+D_{\un d}F_{\ov d}{}^{\un a\un d}\{-D^{\ov a}F^{\ov d\un b\un c}-D^{\ov d}F^{\ov a\un b\un c}\}+D_{\ov d}F^{\ov a\un c}{}_{\un d}\{-D^{\un b}F^{\ov d\un a\un d}+D^{\un d}F^{\ov d\un a\un b}\}-\tfrac{3}{4}D^{\ov a}F^{\un b}{}_{\ov d\ov e}D^{\un a}F^{\un c\ov d\ov e}\big)+D_{\ov d}F_{\un b}{}^{\ov c}{}_{\ov e}\big(F^{\un a\ov b}{}_{\ov f}\{7D^{\ov a}D^{\ov d}F^{\un b\ov e\ov f}+7D^{\ov d}D^{\ov a}F^{\un b\ov e\ov f}\}+D^{\ov a}F_{\un c}{}^{\ov b\ov e}\{-9D^{\un a}F^{\ov d\un b\un c}+10D^{\un b}F^{\ov d\un a\un c}\}-4F^{\un a\ov a}{}_{\ov f}D^{\ov f}D^{\ov d}F^{\un b\ov b\ov e}-14F^{\un a\un b}{}_{\un c}D^{\ov a}D^{\ov d}F^{\un c\ov b\ov e}-5D^{\ov a}F^{\ov d\un b}{}_{\un c}D^{\un a}F^{\un c\ov b\ov e}-3D^{\ov a}F^{\un a\ov e}{}_{\ov f}D^{\ov d}F^{\un b\ov b\ov f}-D^{\ov a}F^{\un a\un b}{}_{\un c}D^{\ov d}F^{\un c\ov b\ov e}+D^{\un b}F^{\un a\ov b\ov e}D_{\un c}F^{\un c\ov a\ov d}\big)+D^{\ov a}F_{\un b}{}^{\ov b\ov c}\big(D^{\un a}F_{\un c\ov d\ov e}\{\tfrac{3}{4}D^{\un b}F^{\un c\ov d\ov e}-D^{\un c}F^{\un b\ov d\ov e}\}+D_{\un c}F_{\ov d}{}^{\un a}{}_{\un d}\{-D^{\un c}F^{\ov d\un b\un d}+D^{\un d}F^{\ov d\un b\un c}\}-\tfrac{1}{4}D^{\un a}F^{\un b}{}_{\ov d\ov e}D_{\un c}F^{\un c\ov d\ov e}+\tfrac{3}{8}D_{\un c}F^{\un a}{}_{\ov d\ov e}D^{\un c}F^{\un b\ov d\ov e}+D_{\un c}F_{\ov d}{}^{\un a\un c}D_{\un d}F^{\ov d\un b\un d}-\tfrac{3}{16}D_{\ov d}F^{\un a}{}_{\ov e\ov f}D^{\ov d}F^{\un b\ov e\ov f}+\tfrac{3}{2}D_{\ov d}F_{\ov e}{}^{\un a}{}_{\un c}D^{\ov d}F^{\ov e\un b\un c}\big)+D_{\un b}D^{\ov a}F_{\un c}{}^{\ov c}{}_{\ov d}\big(-F^{\un b\un c}{}_{\un d}D^{\un d}F^{\un a\ov b\ov d}-2G^{\un a\ov d\ov b\un b\un c}+6G^{\un b\ov d\ov b\un c\un a}-9G^{\un a\ov b\un b\ov d\un c}-6G^{\un a\ov d\un b\ov b\un c}+3G^{\un b\ov b\un a\ov d\un c}+6G^{\un b\ov b\un c\ov d\un a}+6G^{\un b\ov d\un a\ov b\un c}-6G^{\un c\ov b\un b\ov d\un a}\big)+G_{\ov d}{}^{\ov c\ov b}{}_{\ov e\un b}\big(-D^{\ov d}D^{\un a}F^{\un b\ov a\ov e}+\tfrac{1}{2}D^{\ov d}D^{\un b}F^{\un a\ov a\ov e}-\tfrac{3}{2}D^{\ov e}D^{\un a}F^{\un b\ov a\ov d}+\tfrac{3}{4}D^{\ov e}D^{\un b}F^{\un a\ov a\ov d}-2D^{\un a}D^{\ov d}F^{\un b\ov a\ov e}-2D^{\un a}D^{\ov e}F^{\un b\ov a\ov d}+2D^{\un b}D^{\ov d}F^{\un a\ov a\ov e}+2D^{\un b}D^{\ov e}F^{\un a\ov a\ov d}\big)+D_{\un b}D_{\un c}F^{\un a\ov a}{}_{\ov d}\big(-2G^{\ov d\ov b\un c\ov c\un b}-\tilde G^{\ov c\ov b\un b\ov d\un c}-\tilde G^{\ov c\ov b\un c\ov d\un b}-\tfrac{1}{2}G^{\un b\ov c\ov b\ov d\un c}+\tfrac{1}{2}G^{\un c\ov c\ov b\ov d\un b}-\tfrac{1}{2}G^{\un b\ov d\un c\ov c\ov b}+\tfrac{1}{2}G^{\un c\ov d\un b\ov c\ov b}\big)+D^{\ov a}F_{\un b}{}^{\ov b}{}_{\ov d}\big(F^{\un a}{}_{\un c\un d}\{2D^{\un c}D^{\un b}F^{\un d\ov c\ov d}-D^{\un c}D^{\un d}F^{\un b\ov c\ov d}\}+F^{\un a}\{-6D_{\un c}D^{\un b}F^{\un c\ov c\ov d}+3D_{\un c}D^{\un c}F^{\un b\ov c\ov d}\}+3D^{\ov c}F^{\un b}{}_{\ov e\ov f}D^{\ov d}F^{\un a\ov e\ov f}-3D_{\ov e}F^{\un a\ov c}{}_{\ov f}D^{\ov e}F^{\un b\ov d\ov f}\big)+D^{\ov a}F_{\un b}{}^{\ov c}{}_{\ov d}\big(D^{\un b}F_{\un c}{}^{\ov d}{}_{\ov e}\{-\tfrac{33}{2}D^{\un a}F^{\un c\ov b\ov e}+\tfrac{57}{2}D^{\un c}F^{\un a\ov b\ov e}\}+\tfrac{3}{2}D^{\ov b}F^{\un a}{}_{\ov e\ov f}D^{\ov d}F^{\un b\ov e\ov f}-2D^{\un a}F^{\un b\ov b}{}_{\ov e}D_{\un c}F^{\un c\ov d\ov e}-\tfrac{13}{2}D_{\un c}F^{\un a\ov b}{}_{\ov e}D^{\un c}F^{\un b\ov d\ov e}-6D_{\ov e}F^{\un a\ov d}{}_{\ov f}D^{\ov e}F^{\un b\ov b\ov f}\big)+D_{\un b}D^{\ov a}F_{\un c}{}^{\ov b}{}_{\ov d}\big(-2F^{\un a\un b\un c}D_{\un d}F^{\un d\ov c\ov d}+6G^{\un c\ov c\ov d\un a\un b}-12G^{\un a\ov c\un c\ov d\un b}+3G^{\un b\ov d\un c\ov c\un a}+6G^{\un c\ov c\un a\ov d\un b}-3G^{\un c\ov d\un b\ov c\un a}\big)+D_{\un b}D^{\un a}F_{\un c}{}^{\ov a}{}_{\ov d}\big(-\tilde G^{\ov c\ov b\un b\ov d\un c}+2\tilde G^{\ov c\ov b\un c\ov d\un b}+G^{\un b\ov c\ov b\ov d\un c}-G^{\un c\ov c\ov b\ov d\un b}+G^{\un b\ov d\un c\ov c\ov b}-G^{\un c\ov d\un b\ov c\ov b}\big)+D_{\un b}D^{\un a}F_{\un c}{}^{\ov b}{}_{\ov d}\big(-\tfrac{7}{2}G^{\ov a\ov c\un b\ov d\un c}+10G^{\ov a\ov c\un c\ov d\un b}+2G^{\un b\ov c\ov d\ov a\un c}-4G^{\un c\ov c\ov d\ov a\un b}+4G^{\un b\ov a\un c\ov c\ov d}-4G^{\un c\ov a\un b\ov c\ov d}\big)+D_{\un b}D_{\un c}F^{\un a\ov b}{}_{\ov d}\big(-\tfrac{13}{2}G^{\ov a\ov c\un b\ov d\un c}-5G^{\ov a\ov c\un c\ov d\un b}-2G^{\un b\ov c\ov d\ov a\un c}+2G^{\un c\ov c\ov d\ov a\un b}-2G^{\un b\ov a\un c\ov c\ov d}+2G^{\un c\ov a\un b\ov c\ov d}\big)+D_{\ov d}D^{\ov a}F_{\un b}{}^{\ov b}{}_{\ov e}\big(-7G^{\ov d\ov c\un a\ov e\un b}-7G^{\ov d\ov e\un b\ov c\un a}-4\tilde G^{\ov c\ov e\un a\ov d\un b}+8\tilde G^{\ov c\ov e\un b\ov d\un a}+4G^{\un a\ov d\un b\ov c\ov e}-8G^{\un b\ov d\un a\ov c\ov e}\big)+G^{\ov a}{}_{\un b\ov d\un c}\big(-D^{\un a}D^{\un b}D^{\ov d}F^{\un c\ov b\ov c}+2D^{\un a}D^{\un c}D^{\ov d}F^{\un b\ov b\ov c}-D^{\un b}D^{\un a}D^{\ov d}F^{\un c\ov b\ov c}-D^{\un b}D^{\un c}D^{\ov d}F^{\un a\ov b\ov c}+2D^{\un c}D^{\un a}D^{\ov d}F^{\un b\ov b\ov c}-D^{\un c}D^{\un b}D^{\ov d}F^{\un a\ov b\ov c}\big)+G_{\ov d\un b}{}^{\un a}{}_{\un c}\big(D^{\ov a}D^{\un b}D^{\ov d}F^{\un c\ov b\ov c}-\tfrac{1}{2}D^{\ov a}D^{\un c}D^{\ov d}F^{\un b\ov b\ov c}+2D^{\un b}D^{\ov a}D^{\ov d}F^{\un c\ov b\ov c}+2D^{\un b}D^{\ov d}D^{\ov a}F^{\un c\ov b\ov c}-2D^{\un c}D^{\ov a}D^{\ov d}F^{\un b\ov b\ov c}-2D^{\un c}D^{\ov d}D^{\ov a}F^{\un b\ov b\ov c}\big)+D^{\ov a}F_{\un b\ov d\ov e}\big(D^{\un a}F_{\un c}{}^{\ov b\ov c}\{\tfrac{1}{2}D^{\un b}F^{\un c\ov d\ov e}-D^{\un c}F^{\un b\ov d\ov e}\}-6D^{\ov b}F^{\un a\ov d}{}_{\ov f}D^{\ov c}F^{\un b\ov e\ov f}-\tfrac{1}{4}D_{\ov f}F^{\un a\ov b\ov c}D^{\ov f}F^{\un b\ov d\ov e}+3D_{\ov f}F^{\un a\ov c\ov d}D^{\ov f}F^{\un b\ov b\ov e}\big)+D_{\un b}D^{\ov a}F_{\un c}{}^{\ov b\ov c}\big(\tfrac{3}{8}G^{\un a\un b\un c}-\tfrac{7}{8}G^{\un a\un c\un b}+\tfrac{3}{8}G^{\un b\un c\un a}+\tfrac{3}{8}G^{\un c\un a\un b}-\tfrac{3}{8}G^{\un c\un b\un a}\big)+D^{\ov a}D^{\ov b}F_{\un b\ov d\ov e}\big(6F^{\un a\un b}{}_{\un c}D^{\ov c}F^{\un c\ov d\ov e}+12G^{\ov c\ov d\un b\ov e\un a}+\tfrac{7}{2}G^{\un b\ov e\ov d\ov c\un a}+\tfrac{7}{2}G^{\un b\ov c\un a\ov e\ov d}\big)+D^{\ov a}D^{\ov c}F_{\un b\ov d\ov e}\big(-6G^{\ov b\ov e\un a\ov d\un b}+3\tilde G^{\ov e\ov d\un b\ov b\un a}+\tfrac{7}{2}G^{\un a\ov e\ov d\ov b\un b}+\tfrac{7}{2}G^{\un a\ov b\un b\ov e\ov d}\big)+D^{\ov a}D_{\un b}F_{\un c}{}^{\ov b\ov c}\big(\tfrac{1}{4}G^{\un a\un b\un c}-\tfrac{1}{2}G^{\un a\un c\un b}-\tfrac{1}{8}G^{\un b\un a\un c}+\tfrac{1}{4}G^{\un c\un a\un b}\big)+D^{\ov a}D_{\ov d}F_{\un b}{}^{\ov b}{}_{\ov e}\big(-7G^{\ov d\ov c\un a\ov e\un b}-7G^{\ov d\ov e\un b\ov c\un a}+12\tilde G^{\ov c\ov e\un b\ov d\un a}+7G^{\un a\ov d\un b\ov c\ov e}\big)+D^{\ov a}D_{\ov d}F_{\un b}{}^{\ov c}{}_{\ov e}\big(-14G^{\ov d\ov b\un b\ov e\un a}-6\tilde G^{\ov e\ov b\un a\ov d\un b}+9G^{\un a\ov e\ov b\ov d\un b}-12G^{\un b\ov d\un a\ov e\ov b}\big)+D^{\un a}D_{\un b}F_{\un c}{}^{\ov a}{}_{\ov d}\big(-4G^{\ov d\ov c\un b\ov b\un c}+2G^{\ov d\ov c\un c\ov b\un b}-\tilde G^{\ov c\ov b\un b\ov d\un c}+2\tilde G^{\ov c\ov b\un c\ov d\un b}\big)+D^{\un a}D_{\un b}F_{\un c}{}^{\ov c}{}_{\ov d}\big(\tfrac{11}{2}G^{\ov a\ov b\un b\ov d\un c}-11G^{\ov a\ov b\un c\ov d\un b}-8\tilde G^{\ov d\ov b\un b\ov a\un c}+4\tilde G^{\ov d\ov b\un c\ov a\un b}\big)+G^{\ov a}{}_{\ov d\ov e\un b}\big(-\tfrac{3}{2}D^{\ov e}D^{\un a}D^{\ov d}F^{\un b\ov b\ov c}+\tfrac{3}{4}D^{\ov e}D^{\un b}D^{\ov d}F^{\un a\ov b\ov c}-2D^{\un a}D^{\ov e}D^{\ov d}F^{\un b\ov b\ov c}+2D^{\un b}D^{\ov e}D^{\ov d}F^{\un a\ov b\ov c}\big)+G^{\ov b}{}_{\ov d\ov e\un b}\big(3D^{\ov e}D^{\un a}D^{\ov a}F^{\un b\ov c\ov d}-\tfrac{3}{2}D^{\ov e}D^{\un b}D^{\ov a}F^{\un a\ov c\ov d}+4D^{\un a}D^{\ov a}D^{\ov e}F^{\un b\ov c\ov d}+4D^{\un a}D^{\ov e}D^{\ov a}F^{\un b\ov c\ov d}\big)+G_{\ov d}{}^{\ov b}{}_{\un b}{}^{\ov c}{}_{\un c}\big(2D^{\ov d}D^{\un a}F^{\ov a\un b\un c}-D^{\ov d}D^{\un b}F^{\ov a\un a\un c}+4D^{\un a}D^{\ov a}F^{\ov d\un b\un c}+4D^{\un a}D^{\ov d}F^{\ov a\un b\un c}\big)+G^{\ov b}{}_{\un b\ov d\un c}\big(2D^{\un a}D^{\ov a}D^{\un b}F^{\un c\ov c\ov d}-4D^{\un a}D^{\ov a}D^{\un c}F^{\un b\ov c\ov d}+2D^{\un a}D^{\un b}D^{\ov a}F^{\un c\ov c\ov d}-4D^{\un a}D^{\un c}D^{\ov a}F^{\un b\ov c\ov d}\big)+G^{\ov a}{}_{\un b\un c}\big(-\tfrac{1}{2}D^{\un a}D^{\un b}F^{\un c\ov b\ov c}+D^{\un a}D^{\un c}F^{\un b\ov b\ov c}+\tfrac{1}{2}D^{\un b}D^{\un a}F^{\un c\ov b\ov c}-D^{\un b}D^{\un c}F^{\un a\ov b\ov c}\big)+G_{\un b}{}^{\ov b}{}_{\un c}{}^{\ov c}{}_{\un d}\big(-2D^{\un b}D^{\un a}F^{\ov a\un c\un d}+D^{\un b}D^{\un c}F^{\ov a\un a\un d}+2D^{\un c}D^{\un a}F^{\ov a\un b\un d}-D^{\un c}D^{\un b}F^{\ov a\un a\un d}\big)+F^{\un a\ov b}{}_{\ov d}\big(-3D^{\ov c}F_{\un b\ov e\ov f}D^{\ov a}D^{\ov d}F^{\un b\ov e\ov f}+2D_{\un b}F^{\un b\ov a}{}_{\ov e}D_{\un c}D^{\ov e}F^{\un c\ov c\ov d}-3D_{\un b}F^{\un b\ov c}{}_{\ov e}D_{\un c}D^{\ov a}F^{\un c\ov d\ov e}\big)+D_{\ov d}D^{\ov a}F_{\un b}{}^{\ov c}{}_{\ov e}\big(-14G^{\ov d\ov b\un b\ov e\un a}-14G^{\ov d\ov e\un a\ov b\un b}+10G^{\un a\ov e\ov b\ov d\un b}\big)+G^{\ov a\ov c}{}_{\ov d\ov e\un b}\big(-8D^{\ov e}D^{\un a}F^{\un b\ov b\ov d}+4D^{\ov e}D^{\un b}F^{\un a\ov b\ov d}+11D^{\un b}D^{\ov e}F^{\un a\ov b\ov d}\big)+G_{\ov d\ov e}{}^{\ov b}{}_{\un b}\big(\tfrac{1}{2}D^{\ov a}D^{\un a}D^{\ov c}F^{\un b\ov d\ov e}-D^{\ov a}D^{\un b}D^{\ov c}F^{\un a\ov d\ov e}-2D^{\un b}D^{\ov a}D^{\ov c}F^{\un a\ov d\ov e}\big)+G^{\ov a}{}_{\ov d\un b}{}^{\ov b}{}_{\un c}\big(-9D^{\un b}D^{\un a}F^{\un c\ov c\ov d}+\tfrac{9}{2}D^{\un b}D^{\un c}F^{\un a\ov c\ov d}+5D^{\un c}D^{\un a}F^{\un b\ov c\ov d}\big)+G^{\ov c}{}_{\un b\ov d\un c}\big(2D^{\un b}D^{\ov a}D^{\un a}F^{\un c\ov b\ov d}-4D^{\un b}D^{\ov a}D^{\un c}F^{\un a\ov b\ov d}-2D^{\un b}D^{\un c}D^{\ov a}F^{\un a\ov b\ov d}\big)+G^{\ov b}{}_{\un b\un c}\big(\tfrac{1}{2}D^{\ov a}D^{\un a}F^{\ov c\un b\un c}-D^{\ov a}D^{\un b}F^{\ov c\un a\un c}-2D^{\un b}D^{\ov a}F^{\ov c\un a\un c}\big)+F_{\un b\un c\un d}D^{\un c}F_{\ov d}{}^{\un a\un d}\{\tfrac{1}{2}D^{\ov a}D^{\ov d}F^{\un b\ov b\ov c}+\tfrac{1}{2}D^{\ov d}D^{\ov a}F^{\un b\ov b\ov c}\}+D_{\un b}F^{\un b\ov a}{}_{\ov d}\big(D^{\un a}F_{\un c}{}^{\ov b\ov c}D_{\un d}F^{\ov d\un c\un d}+\tfrac{1}{2}D_{\un c}F^{\un c\ov d}{}_{\ov e}D^{\ov e}F^{\un a\ov b\ov c}\big)+D_{\ov d}F_{\un b\ov e\ov f}\big(-\tfrac{3}{2}D^{\ov a}F^{\un a\ov b\ov d}D^{\ov c}F^{\un b\ov e\ov f}+3D^{\ov a}F^{\un a\ov c\ov e}D^{\ov d}F^{\un b\ov b\ov f}\big)+D^{\ov a}D_{\un b}F_{\un c}{}^{\ov b}{}_{\ov d}\big(\tfrac{9}{2}G^{\un a\ov c\un b\ov d\un c}-9G^{\un a\ov c\un c\ov d\un b}\big)+D^{\ov a}D_{\un b}F_{\un c}{}^{\ov c}{}_{\ov d}\big(4G^{\un b\ov b\un a\ov d\un c}-8G^{\un c\ov b\un a\ov d\un b}\big)+D^{\un a}D^{\ov b}F_{\un b\ov d\ov e}\big(\tfrac{7}{2}G^{\ov a\ov e\ov d\ov c\un b}+\tfrac{3}{2}G^{\ov c\ov e\ov d\ov a\un b}\big)+D^{\un a}D_{\ov d}F_{\un b}{}^{\ov b\ov c}\big(-\tfrac{1}{2}G^{\ov a\ov d\un b}+G^{\ov d\ov a\un b}\big)+D^{\un a}D_{\ov d}F_{\un b}{}^{\ov c}{}_{\ov e}\big(-11G^{\ov a\ov e\ov b\ov d\un b}-3G^{\ov d\ov e\ov b\ov a\un b}\big)+D_{\un b}D_{\ov d}F^{\un a\ov b\ov c}\big(-\tfrac{1}{2}G^{\ov a\ov d\un b}-\tfrac{1}{2}G^{\ov d\ov a\un b}\big)+D_{\un b}D_{\ov d}F^{\un b\ov b\ov c}\big(2G^{\ov a\ov d\un a}-G^{\ov d\ov a\un a}\big)+G_{\ov d}{}^{\ov c}{}_{\ov e}{}^{\ov a}{}_{\un b}\big(-5D^{\ov d}D^{\un a}F^{\un b\ov b\ov e}+\tfrac{7}{2}D^{\ov d}D^{\un b}F^{\un a\ov b\ov e}\big)+G^{\ov b\ov c}{}_{\un b}\big(-2D_{\un c}D^{\un a}F^{\ov a\un b\un c}-D_{\un c}D^{\un c}F^{\ov a\un a\un b}\big)+G_{\ov d\un b}{}^{\un a}\big(-\tfrac{1}{4}D^{\ov a}D^{\ov d}F^{\un b\ov b\ov c}-\tfrac{5}{8}D^{\ov d}D^{\ov a}F^{\un b\ov b\ov c}\big)+\tilde G_{\ov d}{}^{\un a}{}_{\un b\un c}\big(\tfrac{1}{2}D^{\un b}D^{\ov a}D^{\ov d}F^{\un c\ov b\ov c}+\tfrac{1}{2}D^{\un b}D^{\ov d}D^{\ov a}F^{\un c\ov b\ov c}\big)-\tfrac{5}{8}F^{\un a}{}_{\ov d\ov e}D_{\un b}F^{\un b\ov d\ov e}D_{\un c}D^{\ov a}F^{\un c\ov b\ov c}+\tfrac{1}{2}D^{\ov a}D^{\un a}F_{\un b\ov d\ov e}G^{\ov b\ov e\ov d\ov c\un b}+2D^{\un a}D^{\ov a}F^{\ov b}{}_{\un b\un c}G^{\ov c\un c\un b}+2D^{\un a}D^{\ov a}F_{\un b}{}^{\ov b}{}_{\ov d}G^{\ov d\ov c\un b}+D^{\un a}D^{\ov a}F_{\un b}{}^{\ov c}{}_{\ov d}G^{\ov b\ov d\un b}-2D^{\un a}D^{\ov a}F_{\un b\ov d\ov e}G^{\ov c\ov e\ov d\ov b\un b}-D_{\un b}D^{\ov a}F^{\un a\ov b}{}_{\ov d}G^{\ov c\ov d\un b}+D_{\un b}D^{\ov a}F^{\un a\ov c}{}_{\ov d}G^{\ov d\ov b\un b}-3D_{\un b}D^{\ov a}F^{\un b\ov b}{}_{\ov d}G^{\ov d\ov c\un a}-6D_{\un b}D^{\ov a}F^{\un b\ov c}{}_{\ov d}G^{\ov b\ov d\un a}-\tfrac{11}{4}D_{\un b}D^{\ov b}F^{\un a}{}_{\ov d\ov e}G^{\ov c\ov e\ov d\ov a\un b}+\tfrac{7}{2}D_{\un b}D^{\ov c}F^{\un a}{}_{\ov d\ov e}G^{\ov a\ov e\ov d\ov b\un b}+4D_{\un b}D_{\un c}F^{\un a\ov c}{}_{\ov d}\tilde G^{\ov d\ov b\un c\ov a\un b}+\tfrac{19}{2}D_{\un b}D_{\ov d}F^{\un a\ov c}{}_{\ov e}G^{\ov d\ov e\ov b\ov a\un b}-2D^{\un a}D^{\ov a}D^{\ov b}F_{\un b\ov d\ov e}G^{\ov d\ov e\ov c\un b}\big]$\allowbreak\ 
$+D_{\un a}F_{\un b\ov a\ov b}\big[F_{\un c\ov c\ov d}\big(D^{\un c}F_{\un d}{}^{\ov b\ov c}\{-D^{\un a}D^{\un b}F^{\un d\ov a\ov d}+2D^{\un a}D^{\un d}F^{\un b\ov a\ov d}+D^{\un b}D^{\un a}F^{\un d\ov a\ov d}-2D^{\un b}D^{\un d}F^{\un a\ov a\ov d}\}+D_{\un d}F^{\un c\ov b\ov c}\{\tfrac{1}{2}D^{\un a}D^{\un b}F^{\un d\ov a\ov d}-D^{\un a}D^{\un d}F^{\un b\ov a\ov d}-\tfrac{1}{2}D^{\un b}D^{\un a}F^{\un d\ov a\ov d}+D^{\un b}D^{\un d}F^{\un a\ov a\ov d}\}+D^{\un c}F^{\ov c\un b}{}_{\un d}\{-D^{\un a}D^{\ov d}F^{\un d\ov a\ov b}+D^{\un d}D^{\ov d}F^{\un a\ov a\ov b}\}+D_{\un d}D^{\ov d}F^{\un d\ov a\ov b}\{-D^{\un a}F^{\ov c\un b\un c}-D^{\un c}F^{\ov c\un a\un b}\}+2D^{\ov a}F_{\ov e}{}^{\un a\un c}D^{\ov b}D^{\ov e}F^{\un b\ov c\ov d}+2D^{\ov b}F_{\ov e}{}^{\un b\un c}D^{\ov a}D^{\ov e}F^{\un a\ov c\ov d}-2D^{\ov c}F_{\ov e}{}^{\un b\un c}D^{\ov d}D^{\ov e}F^{\un a\ov a\ov b}-\tfrac{7}{2}D_{\ov e}F^{\ov a\un b\un c}D^{\ov e}D^{\ov b}F^{\un a\ov c\ov d}-\tfrac{7}{2}D_{\ov e}F^{\ov b\un a\un c}D^{\ov e}D^{\ov a}F^{\un b\ov c\ov d}-\tfrac{5}{2}D_{\ov e}F^{\ov c\un b\un c}D^{\ov e}D^{\ov d}F^{\un a\ov a\ov b}\big)+D_{\ov c}F_{\ov d}{}^{\un b}{}_{\un c}\big(-F^{\ov c\un a}{}_{\un d}D^{\un c}D^{\ov d}F^{\un d\ov a\ov b}+F^{\ov c\un c}{}_{\un d}D^{\un a}D^{\ov d}F^{\un d\ov a\ov b}-F^{\ov d\un a}{}_{\un d}D^{\un c}D^{\ov c}F^{\un d\ov a\ov b}+F^{\ov d\un c}{}_{\un d}D^{\un a}D^{\ov c}F^{\un d\ov a\ov b}+8F^{\un a\ov b}{}_{\ov e}D^{\ov c}D^{\ov d}F^{\un c\ov a\ov e}+2F^{\un a\ov c}{}_{\ov e}D^{\ov e}D^{\ov d}F^{\un c\ov a\ov b}+3F^{\un a\ov d}{}_{\ov e}D^{\ov c}D^{\ov e}F^{\un c\ov a\ov b}+\tfrac{1}{2}F^{\un a\un c}{}_{\un d}D^{\ov c}D^{\ov d}F^{\un d\ov a\ov b}-\tfrac{1}{2}D^{\ov c}F^{\ov d\un a}{}_{\un d}D^{\un c}F^{\un d\ov a\ov b}+\tfrac{1}{2}D^{\ov c}F^{\ov d\un c}{}_{\un d}D^{\un a}F^{\un d\ov a\ov b}-\tfrac{1}{2}D^{\ov c}D^{\ov d}F^{\un a\ov a\ov b}F^{\un c}\big)+D^{\un b}F_{\un c\ov c\ov d}\big(D^{\un a}F_{\un d}{}^{\ov a\ov b}\{\tfrac{1}{2}D^{\un c}F^{\un d\ov c\ov d}-\tfrac{1}{4}D^{\un d}F^{\un c\ov c\ov d}\}+D^{\un a}F_{\un d}{}^{\ov c\ov d}\{-\tfrac{1}{2}D^{\un c}F^{\un d\ov a\ov b}+\tfrac{1}{4}D^{\un d}F^{\un c\ov a\ov b}\}-2D^{\un a}F_{\un d}{}^{\ov b\ov c}D^{\un d}F^{\un c\ov a\ov d}+\tfrac{1}{4}D^{\un c}F_{\un d}{}^{\ov a\ov b}D^{\un d}F^{\un a\ov c\ov d}-6D^{\un c}F_{\un d}{}^{\ov b\ov c}D^{\un d}F^{\un a\ov a\ov d}-\tfrac{1}{4}D^{\un c}F_{\un d}{}^{\ov c\ov d}D^{\un d}F^{\un a\ov a\ov b}\big)+D_{\un c}D_{\ov c}F^{\un a\ov b}{}_{\ov d}\big(F^{\ov c\un c}{}_{\un d}D^{\un d}F^{\un b\ov a\ov d}-12G^{\ov c\ov a\un c\ov d\un b}-12G^{\ov c\ov d\un b\ov a\un c}+10\tilde G^{\ov d\ov a\un c\ov c\un b}+10G^{\un b\ov d\ov a\ov c\un c}-2G^{\un c\ov d\ov a\ov c\un b}+8G^{\un b\ov c\un c\ov d\ov a}-6G^{\un c\ov c\un b\ov d\ov a}\big)+D^{\un b}D_{\ov c}F_{\un c}{}^{\ov b}{}_{\ov d}\big(15G^{\ov c\ov a\un a\ov d\un c}-6G^{\ov c\ov a\un c\ov d\un a}+15G^{\ov c\ov d\un c\ov a\un a}+4G^{\un a\ov d\ov a\ov c\un c}-6G^{\un c\ov d\ov a\ov c\un a}+4G^{\un a\ov c\un c\ov d\ov a}-6G^{\un c\ov c\un a\ov d\ov a}\big)+D_{\ov c}D^{\un b}F_{\un c}{}^{\ov a}{}_{\ov d}\big(6G^{\ov c\ov b\un c\ov d\un a}-4\tilde G^{\ov b\ov d\un a\ov c\un c}+4\tilde G^{\ov b\ov d\un c\ov c\un a}+2G^{\un a\ov b\ov d\ov c\un c}-2G^{\un c\ov b\ov d\ov c\un a}+2G^{\un a\ov c\un c\ov b\ov d}-2G^{\un c\ov c\un a\ov b\ov d}\big)+D_{\ov c}D_{\un c}F^{\un b\ov a}{}_{\ov d}\big(-\tfrac{7}{2}G^{\ov c\ov b\un c\ov d\un a}+2\tilde G^{\ov b\ov d\un a\ov c\un c}-2\tilde G^{\ov b\ov d\un c\ov c\un a}-G^{\un a\ov b\ov d\ov c\un c}+G^{\un c\ov b\ov d\ov c\un a}-G^{\un a\ov c\un c\ov b\ov d}+G^{\un c\ov c\un a\ov b\ov d}\big)+F^{\un b\ov b}{}_{\ov c}\big(D_{\un c}F^{\un c\ov a}{}_{\ov d}\{D_{\un d}D^{\un a}F^{\un d\ov c\ov d}-\tfrac{1}{2}D_{\un d}D^{\un d}F^{\un a\ov c\ov d}\}+D_{\un c}F_{\ov d}{}^{\un a}{}_{\un d}\{D^{\un c}D^{\ov d}F^{\un d\ov a\ov c}-D^{\un d}D^{\ov d}F^{\un c\ov a\ov c}\}-D_{\un c}F_{\ov d}{}^{\un a\un c}D_{\un d}D^{\ov d}F^{\un d\ov a\ov c}-D_{\ov d}F_{\ov e}{}^{\un a}{}_{\un c}D^{\ov d}D^{\ov e}F^{\un c\ov a\ov c}\big)+D_{\un c}F^{\un b\ov a}{}_{\ov c}\big(D^{\un a}F_{\un d}{}^{\ov b}{}_{\ov d}\{-2D^{\un c}F^{\un d\ov c\ov d}+13D^{\un d}F^{\un c\ov c\ov d}\}+D^{\un a}F_{\un d}{}^{\ov c}{}_{\ov d}\{2D^{\un c}F^{\un d\ov b\ov d}-9D^{\un d}F^{\un c\ov b\ov d}\}+F_{\ov d}{}^{\un a\un c}D_{\un d}D^{\ov d}F^{\un d\ov b\ov c}+F_{\ov d}{}^{\un c}{}_{\un d}D^{\un a}D^{\ov d}F^{\un d\ov b\ov c}\big)+D^{\un b}D^{\ov a}F_{\un c\ov c\ov d}\big(-11G^{\ov b\ov c\un a\ov d\un c}-\tfrac{11}{2}\tilde G^{\ov d\ov c\un c\ov b\un a}-2G^{\un a\ov d\ov c\ov b\un c}+3G^{\un c\ov d\ov c\ov b\un a}-2G^{\un a\ov b\un c\ov d\ov c}+3G^{\un c\ov b\un a\ov d\ov c}\big)+D_{\un c}D^{\ov b}F^{\un a}{}_{\ov c\ov d}\big(-11G^{\ov a\ov d\un b\ov c\un c}+\tfrac{11}{2}\tilde G^{\ov d\ov c\un c\ov a\un b}+3G^{\un b\ov d\ov c\ov a\un c}-2G^{\un c\ov d\ov c\ov a\un b}+3G^{\un b\ov a\un c\ov d\ov c}-2G^{\un c\ov a\un b\ov d\ov c}\big)+D_{\un c}D_{\un d}F^{\un b\ov b}{}_{\ov c}\big(G^{\un a\ov c\un c\ov a\un d}+7G^{\un c\ov a\un a\ov c\un d}-G^{\un c\ov c\un a\ov a\un d}+\tfrac{5}{2}G^{\un c\ov c\un d\ov a\un a}-G^{\un d\ov c\un a\ov a\un c}-\tfrac{5}{2}G^{\un d\ov c\un c\ov a\un a}\big)+F^{\un a\ov b}{}_{\ov c}\big(D_{\un c}F^{\un c\ov a}{}_{\ov d}\{-2D_{\un d}D^{\un b}F^{\un d\ov c\ov d}+D_{\un d}D^{\un d}F^{\un b\ov c\ov d}\}+D_{\un c}F_{\ov d}{}^{\un b}{}_{\un d}\{-4D^{\un c}D^{\ov d}F^{\un d\ov a\ov c}+4D^{\un d}D^{\ov d}F^{\un c\ov a\ov c}\}+4D_{\un c}F_{\ov d}{}^{\un b\un c}D_{\un d}D^{\ov d}F^{\un d\ov a\ov c}\big)+D^{\un a}D_{\ov c}F_{\un c}{}^{\ov b}{}_{\ov d}\big(-9G^{\ov c\ov a\un b\ov d\un c}+6G^{\ov c\ov a\un c\ov d\un b}-9G^{\ov c\ov d\un c\ov a\un b}-6G^{\un b\ov d\ov a\ov c\un c}+4G^{\un c\ov c\un b\ov d\ov a}\big)+D_{\un c}D^{\un b}F_{\un d}{}^{\ov a}{}_{\ov c}\big(-2G^{\un a\ov b\un c\ov c\un d}-2G^{\un a\ov b\un d\ov c\un c}-2G^{\un c\ov b\un d\ov c\un a}+2G^{\un d\ov b\un a\ov c\un c}+2G^{\un d\ov b\un c\ov c\un a}\big)+D_{\un c}D^{\un b}F_{\un d}{}^{\ov b}{}_{\ov c}\big(-G^{\un a\ov c\un d\ov a\un c}-3G^{\un c\ov a\un a\ov c\un d}-4G^{\un c\ov c\un d\ov a\un a}+2G^{\un d\ov c\un a\ov a\un c}+4G^{\un d\ov c\un c\ov a\un a}\big)+D_{\un c}D_{\un d}F^{\un b\ov a}{}_{\ov c}\big(5G^{\un a\ov b\un c\ov c\un d}+G^{\un a\ov b\un d\ov c\un c}+\tfrac{3}{2}G^{\un c\ov b\un d\ov c\un a}-G^{\un d\ov b\un a\ov c\un c}-\tfrac{3}{2}G^{\un d\ov b\un c\ov c\un a}\big)+D_{\un c}D_{\ov c}F^{\un b\ov a}{}_{\ov d}\big(18G^{\ov c\ov b\un a\ov d\un c}+18G^{\ov c\ov d\un c\ov b\un a}+18\tilde G^{\ov b\ov d\un a\ov c\un c}-5G^{\un a\ov b\ov d\ov c\un c}-5G^{\un a\ov c\un c\ov b\ov d}\big)+D_{\un c}D_{\ov c}F^{\un b\ov b}{}_{\ov d}\big(6G^{\ov c\ov a\un c\ov d\un a}+6G^{\ov c\ov d\un a\ov a\un c}-6\tilde G^{\ov d\ov a\un c\ov c\un a}+5G^{\un c\ov d\ov a\ov c\un a}+5G^{\un c\ov c\un a\ov d\ov a}\big)+G^{\ov b}{}_{\ov c\un c}\big(-2D^{\un a}D^{\un b}F^{\un c\ov a\ov c}+2D^{\un a}D^{\un c}F^{\un b\ov a\ov c}-2D^{\un b}D^{\un c}F^{\un a\ov a\ov c}-D^{\un c}D^{\un a}F^{\un b\ov a\ov c}+2D^{\un c}D^{\un b}F^{\un a\ov a\ov c}\big)+G_{\ov c}{}^{\ov a}{}_{\un c}\big(-2D^{\un a}D^{\un b}F^{\un c\ov b\ov c}+2D^{\un a}D^{\un c}F^{\un b\ov b\ov c}-2D^{\un b}D^{\un c}F^{\un a\ov b\ov c}-D^{\un c}D^{\un a}F^{\un b\ov b\ov c}+2D^{\un c}D^{\un b}F^{\un a\ov b\ov c}\big)+F_{\ov c}{}^{\un a\un b}\big(D_{\un c}F_{\un d}{}^{\ov a}{}_{\ov d}\{D^{\ov c}D^{\un c}F^{\un d\ov b\ov d}-2D^{\ov c}D^{\un d}F^{\un c\ov b\ov d}\}+D_{\un c}F_{\un d}{}^{\ov b}{}_{\ov d}\{D^{\un c}D^{\ov c}F^{\un d\ov a\ov d}-2D^{\un d}D^{\ov c}F^{\un c\ov a\ov d}\}\big)+D_{\ov c}F_{\ov d}{}^{\un a\un b}\big(-F^{\ov c}{}_{\un c\un d}D^{\un d}D^{\ov d}F^{\un c\ov a\ov b}-F^{\ov d}{}_{\un c\un d}D^{\un d}D^{\ov c}F^{\un c\ov a\ov b}-\tfrac{1}{2}D^{\ov c}F^{\ov d}{}_{\un c\un d}D^{\un d}F^{\un c\ov a\ov b}+\tfrac{3}{2}D^{\ov c}D^{\ov d}F_{\un c}{}^{\ov a\ov b}F^{\un c}\big)+D^{\un a}D^{\ov b}F_{\un c\ov c\ov d}\big(6G^{\ov a\ov d\un b\ov c\un c}-3\tilde G^{\ov d\ov c\un c\ov a\un b}-2G^{\un b\ov d\ov c\ov a\un c}-2G^{\un b\ov a\un c\ov d\ov c}\big)+D^{\un a}D_{\un c}F_{\un d}{}^{\ov a\ov b}\big(-\tfrac{1}{4}G^{\un b\un c\un d}+\tfrac{1}{2}G^{\un b\un d\un c}+\tfrac{1}{4}G^{\un c\un b\un d}-\tfrac{1}{2}G^{\un d\un b\un c}\big)+D^{\un b}D_{\un c}F_{\un d}{}^{\ov b}{}_{\ov c}\big(-2G^{\un a\ov a\un c\ov c\un d}+4G^{\un a\ov a\un d\ov c\un c}+4G^{\un c\ov a\un a\ov c\un d}-8G^{\un d\ov a\un a\ov c\un c}\big)+D_{\un c}D^{\ov a}F^{\un b}{}_{\ov c\ov d}\big(12G^{\ov b\ov c\un a\ov d\un c}+6\tilde G^{\ov d\ov c\un c\ov b\un a}-2G^{\un c\ov d\ov c\ov b\un a}-2G^{\un c\ov b\un a\ov d\ov c}\big)+D_{\un c}D_{\un d}F^{\un a\ov a}{}_{\ov c}\big(-10G^{\un b\ov b\un c\ov c\un d}+8G^{\un c\ov b\un b\ov c\un d}-G^{\un c\ov b\un d\ov c\un b}+G^{\un d\ov b\un c\ov c\un b}\big)+D_{\un c}D_{\un d}F^{\un a\ov b}{}_{\ov c}\big(-2G^{\un b\ov c\un c\ov a\un d}+2G^{\un c\ov c\un b\ov a\un d}-\tfrac{3}{2}G^{\un c\ov c\un d\ov a\un b}+\tfrac{3}{2}G^{\un d\ov c\un c\ov a\un b}\big)+D_{\un c}D_{\ov c}F^{\un c\ov a}{}_{\ov d}\big(-2G^{\ov c\ov b\un b\ov d\un a}-2G^{\ov c\ov d\un a\ov b\un b}+4G^{\ov c\ov d\un b\ov b\un a}+2\tilde G^{\ov b\ov d\un a\ov c\un b}\big)+D_{\un c}D_{\ov c}F^{\un c\ov b}{}_{\ov d}\big(-4G^{\ov c\ov a\un a\ov d\un b}-\tilde G^{\ov d\ov a\un b\ov c\un a}+2G^{\un b\ov d\ov a\ov c\un a}-2G^{\un a\ov c\un b\ov d\ov a}\big)+G_{\ov c\ov d}{}^{\ov a}{}_{\un c}\big(-\tfrac{1}{2}D^{\un a}D^{\un b}D^{\ov b}F^{\un c\ov c\ov d}+D^{\un a}D^{\un c}D^{\ov b}F^{\un b\ov c\ov d}+\tfrac{1}{2}D^{\un b}D^{\un a}D^{\ov b}F^{\un c\ov c\ov d}-D^{\un b}D^{\un c}D^{\ov b}F^{\un a\ov c\ov d}\big)+G^{\ov a}{}_{\un c\un d}\big(-\tfrac{1}{2}D^{\un a}D^{\un b}F^{\ov b\un c\un d}+D^{\un a}D^{\un c}F^{\ov b\un b\un d}+\tfrac{1}{2}D^{\un b}D^{\un a}F^{\ov b\un c\un d}-D^{\un b}D^{\un c}F^{\ov b\un a\un d}\big)+G_{\ov c\un c}{}^{\un b}{}_{\un d}\big(-D^{\un a}D^{\un c}D^{\ov c}F^{\un d\ov a\ov b}+\tfrac{1}{2}D^{\un a}D^{\un d}D^{\ov c}F^{\un c\ov a\ov b}-\tfrac{1}{2}D^{\un d}D^{\un a}D^{\ov c}F^{\un c\ov a\ov b}+D^{\un d}D^{\un c}D^{\ov c}F^{\un a\ov a\ov b}\big)+G_{\un c}{}^{\un a}{}_{\un d}\big(-\tfrac{1}{4}D^{\un b}D^{\un c}F^{\un d\ov a\ov b}+\tfrac{1}{2}D^{\un b}D^{\un d}F^{\un c\ov a\ov b}+\tfrac{1}{4}D^{\un c}D^{\un b}F^{\un d\ov a\ov b}-\tfrac{1}{2}D^{\un c}D^{\un d}F^{\un b\ov a\ov b}\big)+F^{\un a}{}_{\ov c\ov d}\big(D_{\un c}F^{\ov c\un b}{}_{\un d}\{-D^{\un c}D^{\ov d}F^{\un d\ov a\ov b}+D^{\un d}D^{\ov d}F^{\un c\ov a\ov b}\}+D_{\un c}F^{\ov c\un b\un c}D_{\un d}D^{\ov d}F^{\un d\ov a\ov b}\big)+D_{\un c}F^{\un b}{}_{\ov c\ov d}\big(-\tfrac{1}{8}D^{\un a}F_{\un d}{}^{\ov a\ov b}D^{\un c}F^{\un d\ov c\ov d}+4D^{\un a}F_{\un d}{}^{\ov b\ov c}D^{\un d}F^{\un c\ov a\ov d}+\tfrac{1}{8}D^{\un a}F_{\un d}{}^{\ov c\ov d}D^{\un c}F^{\un d\ov a\ov b}\big)+D^{\un a}D^{\ov a}F_{\un c\ov c\ov d}\big(-4G^{\ov b\ov c\un c\ov d\un b}-2G^{\un c\ov d\ov c\ov b\un b}-2G^{\un c\ov b\un b\ov d\ov c}\big)+D^{\un a}D_{\ov c}F_{\un c}{}^{\ov a}{}_{\ov d}\big(8\tilde G^{\ov b\ov d\un b\ov c\un c}-4\tilde G^{\ov b\ov d\un c\ov c\un b}-4G^{\un b\ov c\un c\ov b\ov d}\big)+D_{\un c}D^{\ov b}F^{\un b}{}_{\ov c\ov d}\big(-4G^{\ov a\ov d\un c\ov c\un a}-2G^{\un a\ov d\ov c\ov a\un c}-2G^{\un a\ov a\un c\ov d\ov c}\big)+D_{\un c}D_{\ov c}F^{\un a\ov a}{}_{\ov d}\big(-18G^{\ov c\ov b\un b\ov d\un c}-18G^{\ov c\ov d\un c\ov b\un b}-17\tilde G^{\ov b\ov d\un b\ov c\un c}\big)+D_{\ov c}D^{\un b}F_{\un c}{}^{\ov b}{}_{\ov d}\big(\tfrac{19}{2}G^{\ov c\ov a\un a\ov d\un c}-5G^{\ov c\ov d\un a\ov a\un c}+8G^{\ov c\ov d\un c\ov a\un a}\big)+D_{\ov c}D_{\un c}F^{\un b\ov b}{}_{\ov d}\big(-\tfrac{25}{2}G^{\ov c\ov a\un a\ov d\un c}+\tfrac{7}{2}G^{\ov c\ov d\un a\ov a\un c}-\tfrac{9}{2}G^{\ov c\ov d\un c\ov a\un a}\big)+G^{\un b\ov b}{}_{\un c\ov c\un d}\big(-3D^{\un a}D^{\un c}F^{\un d\ov a\ov c}+6D^{\un a}D^{\un d}F^{\un c\ov a\ov c}+4D^{\un c}D^{\un a}F^{\un d\ov a\ov c}\big)+D^{\un b}F_{\un c}{}^{\ov b}{}_{\ov c}\big(-4D^{\un a}F_{\un d}{}^{\ov c}{}_{\ov d}D^{\un d}F^{\un c\ov a\ov d}+6D^{\un c}F_{\un d}{}^{\ov c}{}_{\ov d}D^{\un d}F^{\un a\ov a\ov d}\big)+D^{\ov b}D_{\ov c}F^{\un b}{}_{\ov d\ov e}\big(-2G^{\ov a\ov e\ov d\ov c\un a}-2G^{\ov c\ov e\ov d\ov a\un a}\big)+D^{\un a}D_{\un c}F_{\un d}{}^{\ov b}{}_{\ov c}\big(-3G^{\un c\ov a\un b\ov c\un d}+6G^{\un d\ov a\un b\ov c\un c}\big)+D^{\un b}D_{\ov c}F_{\un c}{}^{\ov a}{}_{\ov d}\big(-15\tilde G^{\ov b\ov d\un a\ov c\un c}+6\tilde G^{\ov b\ov d\un c\ov c\un a}\big)+D_{\un c}D^{\ov a}F^{\un c}{}_{\ov c\ov d}\big(-G^{\ov b\ov c\un b\ov d\un a}-\tfrac{1}{2}\tilde G^{\ov d\ov c\un a\ov b\un b}\big)+D_{\un c}D^{\ov b}F^{\un c}{}_{\ov c\ov d}\big(2G^{\ov a\ov d\un a\ov c\un b}-\tilde G^{\ov d\ov c\un b\ov a\un a}\big)+D_{\un c}D^{\un a}F_{\un d}{}^{\ov a\ov b}\big(\tfrac{1}{4}G^{\un b\un c\un d}-\tfrac{1}{4}G^{\un c\un b\un d}\big)+D_{\un c}D^{\un a}F_{\un d}{}^{\ov b}{}_{\ov c}\big(G^{\un c\ov c\un d\ov a\un b}-G^{\un d\ov c\un c\ov a\un b}\big)+D_{\un c}D_{\un d}F^{\un a\ov a\ov b}\big(-\tfrac{1}{2}G^{\un b\un c\un d}+\tfrac{1}{2}G^{\un c\un b\un d}\big)+D_{\ov c}D_{\un c}F^{\un a\ov a}{}_{\ov d}\big(-10G^{\ov c\ov b\un b\ov d\un c}+G^{\ov c\ov b\un c\ov d\un b}\big)+D_{\ov c}D_{\un c}F^{\un a\ov b}{}_{\ov d}\big(-2G^{\ov c\ov d\un b\ov a\un c}+\tfrac{3}{2}G^{\ov c\ov d\un c\ov a\un b}\big)+D_{\ov c}D_{\ov d}F^{\un a\ov b}{}_{\ov e}\big(2G^{\ov c\ov e\ov a\ov d\un b}+6G^{\ov d\ov e\ov a\ov c\un b}\big)+D_{\ov c}D_{\ov d}F^{\un b\ov b}{}_{\ov e}\big(-8G^{\ov c\ov e\ov a\ov d\un a}-7G^{\ov d\ov e\ov a\ov c\un a}\big)+G^{\ov a}{}_{\ov c\ov d}{}^{\ov b}{}_{\un c}\big(\tfrac{1}{2}D^{\un a}D^{\un b}F^{\un c\ov c\ov d}-\tfrac{1}{2}D^{\un b}D^{\un a}F^{\un c\ov c\ov d}\big)+G^{\ov b}{}_{\ov c}{}^{\un a}\big(2D_{\un c}D^{\un b}F^{\un c\ov a\ov c}-\tfrac{3}{2}D_{\un c}D^{\un c}F^{\un b\ov a\ov c}\big)+G_{\ov c}{}^{\ov a\un a}\big(4D_{\un c}D^{\un b}F^{\un c\ov b\ov c}-\tfrac{5}{2}D_{\un c}D^{\un c}F^{\un b\ov b\ov c}\big)+G_{\ov c}{}^{\ov a\un b}\big(-D_{\un c}D^{\un a}F^{\un c\ov b\ov c}+\tfrac{3}{2}D_{\un c}D^{\un c}F^{\un a\ov b\ov c}\big)+G^{\ov a}{}_{\ov c}{}^{\un a}{}_{\ov d\un c}\big(2D^{\ov b}D^{\un b}F^{\un c\ov c\ov d}-4D^{\ov b}D^{\un c}F^{\un b\ov c\ov d}\big)+G^{\ov b}{}_{\ov c}{}^{\un b}{}_{\ov d\un c}\big(2D^{\ov a}D^{\un a}F^{\un c\ov c\ov d}-4D^{\ov a}D^{\un c}F^{\un a\ov c\ov d}\big)+G_{\ov c}{}^{\un a}{}_{\un c}\big(-\tfrac{1}{4}D^{\ov c}D^{\un b}F^{\un c\ov a\ov b}+\tfrac{1}{2}D^{\ov c}D^{\un c}F^{\un b\ov a\ov b}\big)+G_{\ov c}{}^{\un b}{}_{\un c}\big(\tfrac{1}{8}D^{\ov c}D^{\un a}F^{\un c\ov a\ov b}-\tfrac{1}{4}D^{\ov c}D^{\un c}F^{\un a\ov a\ov b}\big)+G_{\ov c\un c}{}^{\un a}\big(-D^{\un b}D^{\ov c}F^{\un c\ov a\ov b}+D^{\un c}D^{\ov c}F^{\un b\ov a\ov b}\big)+G_{\ov c\un c}{}^{\un b}\big(\tfrac{3}{4}D^{\un a}D^{\ov c}F^{\un c\ov a\ov b}-\tfrac{3}{4}D^{\un c}D^{\ov c}F^{\un a\ov a\ov b}\big)+G_{\ov c\un c}{}^{\un a\un b}\big(-D_{\un d}D^{\un c}D^{\ov c}F^{\un d\ov a\ov b}+\tfrac{1}{2}D_{\un d}D^{\un d}D^{\ov c}F^{\un c\ov a\ov b}\big)+6D^{\un a}F_{\un c}{}^{\ov b}{}_{\ov c}D^{\un b}F_{\un d}{}^{\ov a}{}_{\ov d}D^{\un c}F^{\un d\ov c\ov d}-2D^{\ov a}D_{\ov c}F^{\un a}{}_{\ov d\ov e}G^{\ov c\ov e\ov d\ov b\un b}+6D^{\un b}D^{\ov b}F_{\un c\ov c\ov d}G^{\ov a\ov d\un c\ov c\un a}+6D_{\un c}D^{\ov a}F^{\un a}{}_{\ov c\ov d}G^{\ov b\ov c\un c\ov d\un b}-3D_{\un c}D^{\un a}F_{\un d}{}^{\ov a}{}_{\ov c}G^{\un c\ov b\un b\ov c\un d}+D_{\un c}D^{\un c}F^{\un a\ov a}{}_{\ov c}G^{\ov b\ov c\un b}-\tfrac{1}{4}D_{\un c}D_{\ov c}F^{\un c\ov a\ov b}G^{\ov c\un a\un b}+\tfrac{7}{2}D_{\ov c}D^{\ov a}F^{\un b}{}_{\ov d\ov e}G^{\ov c\ov e\ov d\ov b\un a}+\tfrac{7}{2}D_{\ov c}D^{\ov b}F^{\un a}{}_{\ov d\ov e}G^{\ov c\ov e\ov d\ov a\un b}-\tfrac{11}{4}D_{\ov c}D^{\ov b}F^{\un b}{}_{\ov d\ov e}G^{\ov a\ov e\ov d\ov c\un a}+4D_{\ov c}D^{\un a}F_{\un c}{}^{\ov a}{}_{\ov d}G^{\ov c\ov b\un b\ov d\un c}-D_{\ov c}D^{\un a}F_{\un c}{}^{\ov b}{}_{\ov d}G^{\ov c\ov d\un c\ov a\un b}\big]$\allowbreak\ 
$+F_{\un a\ov a\ov b}\big[F_{\un b\ov c\ov d}\big(D_{\un c}D^{\ov b}F_{\un d}{}^{\ov c\ov d}\{-D^{\un c}D^{\un a}F^{\ov a\un b\un d}-\tfrac{1}{2}D^{\un c}D^{\un d}F^{\ov a\un a\un b}+D^{\un d}D^{\un a}F^{\ov a\un b\un c}+\tfrac{1}{2}D^{\un d}D^{\un c}F^{\ov a\un a\un b}\}+D_{\un c}D^{\un a}F_{\un d}{}^{\ov c\ov d}\{\tfrac{1}{4}D^{\un c}D^{\un b}F^{\un d\ov a\ov b}-\tfrac{1}{4}D^{\un c}D^{\un d}F^{\un b\ov a\ov b}-\tfrac{1}{4}D^{\un d}D^{\un b}F^{\un c\ov a\ov b}+\tfrac{1}{4}D^{\un d}D^{\un c}F^{\un b\ov a\ov b}\}+D_{\un c}D^{\un b}F_{\un d}{}^{\ov a\ov d}\{-2D^{\un c}D^{\un a}F^{\un d\ov b\ov c}+2D^{\un c}D^{\un d}F^{\un a\ov b\ov c}+2D^{\un d}D^{\un a}F^{\un c\ov b\ov c}-2D^{\un d}D^{\un c}F^{\un a\ov b\ov c}\}+D_{\ov e}F^{\ov b\un b}{}_{\un c}\{D^{\ov e}D^{\un a}D^{\ov a}F^{\un c\ov c\ov d}-\tfrac{1}{2}D^{\ov e}D^{\un c}D^{\ov a}F^{\un a\ov c\ov d}+2D^{\un a}D^{\ov e}D^{\ov a}F^{\un c\ov c\ov d}\}+D^{\un a}D^{\ov b}F_{\un c}{}^{\ov d}{}_{\ov e}\{-4D^{\ov a}D^{\un b}F^{\un c\ov c\ov e}+2D^{\ov a}D^{\un c}F^{\un b\ov c\ov e}+5D^{\un c}D^{\ov a}F^{\un b\ov c\ov e}\}+D^{\un b}D_{\ov e}F_{\un c}{}^{\ov a\ov d}\{4D^{\ov e}D^{\un a}F^{\un c\ov b\ov c}-2D^{\ov e}D^{\un c}F^{\un a\ov b\ov c}+4D^{\un a}D^{\ov e}F^{\un c\ov b\ov c}\}+D_{\un c}D_{\ov e}F^{\un a\ov a\ov d}\{-4D^{\ov e}D^{\un b}F^{\un c\ov b\ov c}+2D^{\ov e}D^{\un c}F^{\un b\ov b\ov c}-4D^{\un b}D^{\ov e}F^{\un c\ov b\ov c}\}+D_{\ov e}D^{\ov b}F_{\un c}{}^{\ov c\ov d}\{D^{\ov e}D^{\un a}F^{\ov a\un b\un c}+\tfrac{1}{2}D^{\ov e}D^{\un c}F^{\ov a\un a\un b}+2D^{\un a}D^{\ov e}F^{\ov a\un b\un c}\}+D_{\un c}F^{\ov b\un b\un c}\{D_{\un d}D^{\un a}D^{\ov a}F^{\un d\ov c\ov d}-\tfrac{1}{2}D_{\un d}D^{\un d}D^{\ov a}F^{\un a\ov c\ov d}\}+D_{\un c}D^{\ov a}F^{\un a\ov d}{}_{\ov e}\{-4D^{\ov b}D^{\un b}F^{\un c\ov c\ov e}+2D^{\ov b}D^{\un c}F^{\un b\ov c\ov e}\}+D_{\un c}D^{\ov b}F^{\un a\ov d}{}_{\ov e}\{5D^{\un b}D^{\ov a}F^{\un c\ov c\ov e}-2D^{\un c}D^{\ov a}F^{\un b\ov c\ov e}\}+D_{\un c}D^{\ov b}F^{\un c\ov c\ov d}\{D_{\un d}D^{\un a}F^{\ov a\un b\un d}+\tfrac{1}{2}D_{\un d}D^{\un d}F^{\ov a\un a\un b}\}+D_{\un c}D^{\un a}F^{\un c\ov c\ov d}\{-\tfrac{1}{4}D_{\un d}D^{\un b}F^{\un d\ov a\ov b}+\tfrac{1}{4}D_{\un d}D^{\un d}F^{\un b\ov a\ov b}\}+D_{\un c}D^{\un b}F^{\un c\ov a\ov d}\{2D_{\un d}D^{\un a}F^{\un d\ov b\ov c}-2D_{\un d}D^{\un d}F^{\un a\ov b\ov c}\}+D_{\un c}D_{\un d}F^{\un a\ov b\ov c}\{-\tfrac{1}{2}D^{\un c}D^{\un d}F^{\un b\ov a\ov d}+\tfrac{1}{2}D^{\un d}D^{\un c}F^{\un b\ov a\ov d}\}+D_{\un c}D_{\un d}F^{\un a\ov c\ov d}\{\tfrac{1}{16}D^{\un c}D^{\un d}F^{\un b\ov a\ov b}-\tfrac{1}{16}D^{\un d}D^{\un c}F^{\un b\ov a\ov b}\}+D_{\ov e}D^{\un a}F_{\un c}{}^{\ov c\ov d}\{-\tfrac{1}{4}D^{\ov e}D^{\un b}F^{\un c\ov a\ov b}+\tfrac{1}{4}D^{\ov e}D^{\un c}F^{\un b\ov a\ov b}\}+D_{\ov e}D^{\un b}F_{\un c}{}^{\ov a\ov d}\{2D^{\ov e}D^{\un a}F^{\un c\ov b\ov c}-2D^{\ov e}D^{\un c}F^{\un a\ov b\ov c}\}-2D^{\ov a}F_{\ov e}{}^{\un b}{}_{\un c}D^{\un a}D^{\ov b}D^{\ov e}F^{\un c\ov c\ov d}-2D^{\ov b}F_{\ov e}{}^{\un b}{}_{\un c}D^{\un c}D^{\ov a}D^{\ov e}F^{\un a\ov c\ov d}+2D_{\ov e}F^{\ov a\un b}{}_{\un c}D^{\un c}D^{\ov e}D^{\ov b}F^{\un a\ov c\ov d}-2D^{\ov a}D^{\ov c}F^{\un b}{}_{\ov e\ov f}D^{\ov b}D^{\ov d}F^{\un a\ov e\ov f}+4D^{\ov a}D_{\ov e}F^{\un b\ov d}{}_{\ov f}D^{\ov b}D^{\ov e}F^{\un a\ov c\ov f}-2D^{\ov a}D_{\ov e}F_{\un c}{}^{\ov c\ov d}D^{\un a}D^{\ov b}F^{\ov e\un b\un c}+2D^{\ov b}D_{\ov e}F_{\un c}{}^{\ov c\ov d}D^{\un c}D^{\ov a}F^{\ov e\un a\un b}-D^{\un a}D^{\ov a}F^{\un b\ov c}{}_{\ov e}D_{\un c}D^{\ov b}F^{\un c\ov d\ov e}-8D^{\un a}D^{\ov a}F_{\un c}{}^{\ov c}{}_{\ov e}D^{\un b}D^{\ov b}F^{\un c\ov d\ov e}-D^{\un b}D^{\ov b}F^{\un a\ov d}{}_{\ov e}D_{\un c}D^{\ov a}F^{\un c\ov c\ov e}+2D^{\un b}D_{\ov e}F^{\un a\ov b\ov c}D_{\un c}D^{\ov e}F^{\un c\ov a\ov d}+\tfrac{1}{2}D_{\un c}D^{\un c}F^{\un a\ov b\ov c}D_{\un d}D^{\un d}F^{\un b\ov a\ov d}-\tfrac{1}{16}D_{\un c}D^{\un c}F^{\un a\ov c\ov d}D_{\un d}D^{\un d}F^{\un b\ov a\ov b}-2D_{\un c}D_{\ov e}F^{\ov b\un a\un b}D^{\ov e}D^{\ov a}F^{\un c\ov c\ov d}-6D_{\ov e}D^{\ov a}F^{\un b\ov c}{}_{\ov f}D^{\ov e}D^{\ov b}F^{\un a\ov d\ov f}+\tfrac{1}{2}D_{\ov e}D_{\un c}F^{\un a\ov b\ov c}D^{\ov e}D^{\un c}F^{\un b\ov a\ov d}-\tfrac{1}{16}D_{\ov e}D_{\un c}F^{\un a\ov c\ov d}D^{\ov e}D^{\un c}F^{\un b\ov a\ov b}+4D_{\ov e}D_{\ov f}F^{\un a\ov b\ov c}D^{\ov e}D^{\ov f}F^{\un b\ov a\ov d}\big)+F_{\ov c\un b\un c}\big(D_{\un d}D_{\ov d}F^{\un b\ov a\ov b}\{D^{\un c}D^{\ov c}F^{\ov d\un a\un d}+D^{\un c}D^{\ov d}F^{\ov c\un a\un d}-D^{\un d}D^{\ov c}F^{\ov d\un a\un c}-D^{\un d}D^{\ov d}F^{\ov c\un a\un c}\}+D^{\ov c}D^{\ov b}F^{\un b}{}_{\ov d\ov e}\{-\tfrac{7}{2}D^{\un a}D^{\ov a}F^{\un c\ov d\ov e}+\tfrac{3}{4}D^{\un c}D^{\ov a}F^{\un a\ov d\ov e}\}+D^{\ov c}D_{\ov d}F^{\un b\ov a}{}_{\ov e}\{7D^{\un a}D^{\ov d}F^{\un c\ov b\ov e}-\tfrac{3}{2}D^{\un c}D^{\ov d}F^{\un a\ov b\ov e}\}+D^{\ov c}D_{\ov d}F^{\un b\ov b}{}_{\ov e}\{-3D^{\ov d}D^{\un a}F^{\un c\ov a\ov e}+\tfrac{3}{2}D^{\ov d}D^{\un c}F^{\un a\ov a\ov e}\}+D^{\un c}D^{\ov c}F_{\un d}{}^{\ov b}{}_{\ov d}\{4D^{\un d}D^{\un a}F^{\un b\ov a\ov d}-D^{\un d}D^{\un b}F^{\un a\ov a\ov d}\}+D^{\un c}D_{\ov d}F^{\un b\ov a\ov b}\{D_{\un d}D^{\ov c}F^{\ov d\un a\un d}+D_{\un d}D^{\ov d}F^{\ov c\un a\un d}\}+D_{\un d}D^{\ov c}F^{\un c\ov b}{}_{\ov d}\{-4D^{\un d}D^{\un a}F^{\un b\ov a\ov d}+D^{\un d}D^{\un b}F^{\un a\ov a\ov d}\}+D_{\un d}D^{\ov c}F^{\un d\ov b}{}_{\ov d}\{4D^{\un c}D^{\un a}F^{\un b\ov a\ov d}-D^{\un c}D^{\un b}F^{\un a\ov a\ov d}\}+D_{\ov d}D^{\ov c}F^{\un c\ov b}{}_{\ov e}\{4D^{\ov d}D^{\un a}F^{\un b\ov a\ov e}-D^{\ov d}D^{\un b}F^{\un a\ov a\ov e}\}+D_{\ov d}D_{\ov e}F^{\un b\ov a\ov b}\{D^{\ov d}D^{\ov c}F^{\ov e\un a\un c}+D^{\ov d}D^{\ov e}F^{\ov c\un a\un c}\}+D_{\ov d}F_{\ov e}{}^{\un a\un b}D^{\ov d}D^{\ov c}D^{\ov e}F^{\un c\ov a\ov b}-\tfrac{3}{2}D_{\ov d}F_{\ov e}{}^{\un a\un c}D^{\ov c}D^{\ov d}D^{\ov e}F^{\un b\ov a\ov b}-2D^{\ov a}D^{\ov c}F^{\un c}{}_{\ov d\ov e}D^{\un a}D^{\ov b}F^{\un b\ov d\ov e}-\tfrac{3}{2}D^{\ov c}D_{\ov d}F_{\ov e}{}^{\un a\un b}D^{\ov d}D^{\ov e}F^{\un c\ov a\ov b}-4D^{\un a}D_{\ov d}F^{\un b\ov b}{}_{\ov e}D^{\ov d}D^{\ov c}F^{\un c\ov a\ov e}\big)+F_{\un b}\big(D^{\un a}D^{\ov a}F_{\un c\ov c\ov d}\{\tfrac{1}{4}D^{\un b}D^{\ov b}F^{\un c\ov c\ov d}-D^{\un c}D^{\ov b}F^{\un b\ov c\ov d}\}+D^{\un a}D_{\ov c}F_{\un c}{}^{\ov b}{}_{\ov d}\{-\tfrac{1}{2}D^{\un b}D^{\ov c}F^{\un c\ov a\ov d}+2D^{\un c}D^{\ov c}F^{\un b\ov a\ov d}\}+D_{\un c}D^{\ov b}F^{\un c}{}_{\ov c\ov d}\{-\tfrac{3}{2}D^{\un a}D^{\ov a}F^{\un b\ov c\ov d}+\tfrac{3}{4}D^{\un b}D^{\ov a}F^{\un a\ov c\ov d}\}+D_{\un c}D_{\ov c}F^{\un b\ov b}{}_{\ov d}\{-D^{\ov c}D^{\un a}F^{\un c\ov a\ov d}+\tfrac{1}{2}D^{\ov c}D^{\un c}F^{\un a\ov a\ov d}\}+D_{\un c}D_{\ov c}F^{\un c\ov a}{}_{\ov d}\{3D^{\un a}D^{\ov c}F^{\un b\ov b\ov d}-\tfrac{3}{2}D^{\un b}D^{\ov c}F^{\un a\ov b\ov d}\}+D_{\un c}D_{\ov c}F^{\un c\ov b}{}_{\ov d}\{-3D^{\ov c}D^{\un a}F^{\un b\ov a\ov d}+\tfrac{3}{2}D^{\ov c}D^{\un b}F^{\un a\ov a\ov d}\}-\tfrac{3}{2}D_{\ov c}F_{\ov d}{}^{\un a\un b}D_{\un c}D^{\ov c}D^{\ov d}F^{\un c\ov a\ov b}-\tfrac{1}{2}D_{\ov c}F_{\ov d}{}^{\un a}{}_{\un c}D^{\un c}D^{\ov c}D^{\ov d}F^{\un b\ov a\ov b}+\tfrac{1}{4}D_{\un c}D^{\ov a}F^{\un a}{}_{\ov c\ov d}D^{\un c}D^{\ov b}F^{\un b\ov c\ov d}-\tfrac{1}{2}D_{\un c}D_{\ov c}F^{\un a\ov b}{}_{\ov d}D^{\un c}D^{\ov c}F^{\un b\ov a\ov d}-\tfrac{1}{2}D_{\un c}D_{\ov c}F_{\ov d}{}^{\un a\un b}D^{\ov c}D^{\ov d}F^{\un c\ov a\ov b}-\tfrac{3}{2}D_{\un c}D_{\ov c}F_{\ov d}{}^{\un a\un c}D^{\ov c}D^{\ov d}F^{\un b\ov a\ov b}\big)+F^{\un a}{}_{\ov c\ov d}\big(D_{\un b}D^{\ov a}F_{\un c}{}^{\ov c}{}_{\ov e}\{-2D^{\un b}D^{\ov b}F^{\un c\ov d\ov e}+2D^{\un c}D^{\ov b}F^{\un b\ov d\ov e}\}+D_{\un b}D_{\ov e}F_{\un c}{}^{\ov a\ov b}\{\tfrac{1}{4}D^{\un b}D^{\ov e}F^{\un c\ov c\ov d}-\tfrac{1}{4}D^{\un c}D^{\ov e}F^{\un b\ov c\ov d}\}+D_{\un b}D_{\ov e}F_{\un c}{}^{\ov a\ov d}\{2D^{\un b}D^{\ov e}F^{\un c\ov b\ov c}-2D^{\un c}D^{\ov e}F^{\un b\ov b\ov c}\}+2D^{\ov a}D^{\ov c}F_{\un b\ov e\ov f}D^{\ov b}D^{\ov d}F^{\un b\ov e\ov f}-4D^{\ov a}D_{\ov e}F_{\un b}{}^{\ov d}{}_{\ov f}D^{\ov b}D^{\ov e}F^{\un b\ov c\ov f}+2D_{\un b}D^{\ov a}F^{\un b\ov c}{}_{\ov e}D_{\un c}D^{\ov b}F^{\un c\ov d\ov e}-\tfrac{1}{4}D_{\un b}D_{\ov e}F^{\un b\ov a\ov b}D_{\un c}D^{\ov e}F^{\un c\ov c\ov d}-2D_{\un b}D_{\ov e}F^{\un b\ov a\ov d}D_{\un c}D^{\ov e}F^{\un c\ov b\ov c}+6D_{\ov e}D^{\ov a}F_{\un b}{}^{\ov c}{}_{\ov f}D^{\ov e}D^{\ov b}F^{\un b\ov d\ov f}-\tfrac{1}{4}D_{\ov e}D_{\ov f}F_{\un b}{}^{\ov a\ov b}D^{\ov e}D^{\ov f}F^{\un b\ov c\ov d}-4D_{\ov e}D_{\ov f}F_{\un b}{}^{\ov a\ov d}D^{\ov e}D^{\ov f}F^{\un b\ov b\ov c}\big)+F^{\un a}{}_{\un b\un c}\big(D^{\un b}D^{\ov a}F_{\un d\ov c\ov d}\{-\tfrac{1}{4}D^{\un c}D^{\ov b}F^{\un d\ov c\ov d}+\tfrac{3}{2}D^{\un d}D^{\ov b}F^{\un c\ov c\ov d}\}+D^{\un b}D_{\ov c}F_{\un d}{}^{\ov b}{}_{\ov d}\{\tfrac{1}{2}D^{\un c}D^{\ov c}F^{\un d\ov a\ov d}-5D^{\un d}D^{\ov c}F^{\un c\ov a\ov d}\}+2D^{\ov a}D_{\ov c}F^{\un b}{}_{\ov d\ov e}D^{\ov b}D^{\ov c}F^{\un c\ov d\ov e}+D^{\un b}D^{\ov b}F^{\un c}{}_{\ov c\ov d}D_{\un d}D^{\ov a}F^{\un d\ov c\ov d}+4D^{\un b}D_{\ov c}F^{\un c\ov b}{}_{\ov d}D_{\un d}D^{\ov c}F^{\un d\ov a\ov d}-D_{\un d}D^{\ov a}F^{\un b}{}_{\ov c\ov d}D^{\un d}D^{\ov b}F^{\un c\ov c\ov d}-4D_{\un d}D_{\ov c}F^{\un b\ov a}{}_{\ov d}D^{\un d}D^{\ov c}F^{\un c\ov b\ov d}+3D_{\ov c}D^{\ov a}F^{\un b}{}_{\ov d\ov e}D^{\ov c}D^{\ov b}F^{\un c\ov d\ov e}+8D_{\ov c}D_{\ov d}F^{\un b\ov a}{}_{\ov e}D^{\ov c}D^{\ov d}F^{\un c\ov b\ov e}\big)+F^{\un a\ov b}{}_{\ov c}\big(D_{\un b}D^{\ov a}F_{\un c\ov d\ov e}\{-\tfrac{1}{2}D^{\un b}D^{\ov c}F^{\un c\ov d\ov e}+\tfrac{1}{2}D^{\un c}D^{\ov c}F^{\un b\ov d\ov e}\}+D_{\un b}D_{\ov d}F_{\un c}{}^{\ov a}{}_{\ov e}\{-2D^{\un b}D^{\ov d}F^{\un c\ov c\ov e}+2D^{\un c}D^{\ov d}F^{\un b\ov c\ov e}\}+D^{\ov a}D_{\ov d}F_{\un b\ov e\ov f}D^{\ov c}D^{\ov d}F^{\un b\ov e\ov f}+\tfrac{1}{2}D_{\un b}D^{\ov a}F^{\un b}{}_{\ov d\ov e}D_{\un c}D^{\ov c}F^{\un c\ov d\ov e}+2D_{\un b}D_{\ov d}F^{\un b\ov a}{}_{\ov e}D_{\un c}D^{\ov d}F^{\un c\ov c\ov e}+\tfrac{3}{2}D_{\ov d}D^{\ov a}F_{\un b\ov e\ov f}D^{\ov d}D^{\ov c}F^{\un b\ov e\ov f}+4D_{\ov d}D_{\ov e}F_{\un b}{}^{\ov a}{}_{\ov f}D^{\ov d}D^{\ov e}F^{\un b\ov c\ov f}\big)+F_{\un b\un c\un d}\big(D^{\un c}D^{\ov b}F^{\un d}{}_{\ov c\ov d}\{\tfrac{1}{2}D^{\un a}D^{\ov a}F^{\un b\ov c\ov d}-\tfrac{1}{4}D^{\un b}D^{\ov a}F^{\un a\ov c\ov d}\}+D^{\un c}D_{\ov c}F^{\un d\ov a}{}_{\ov d}\{-D^{\un a}D^{\ov c}F^{\un b\ov b\ov d}+\tfrac{1}{2}D^{\un b}D^{\ov c}F^{\un a\ov b\ov d}\}+D^{\un c}D_{\ov c}F^{\un d\ov b}{}_{\ov d}\{D^{\ov c}D^{\un a}F^{\un b\ov a\ov d}-\tfrac{1}{2}D^{\ov c}D^{\un b}F^{\un a\ov a\ov d}\}+\tfrac{1}{2}D_{\ov c}F_{\ov d}{}^{\un a\un b}D^{\un c}D^{\ov c}D^{\ov d}F^{\un d\ov a\ov b}+\tfrac{1}{2}D^{\un c}D_{\ov c}F_{\ov d}{}^{\un a\un d}D^{\ov c}D^{\ov d}F^{\un b\ov a\ov b}\big)+G_{\un b\ov c\un c}{}^{\ov a}{}_{\un d}\big(D^{\un b}D^{\un c}D^{\un a}F^{\un d\ov b\ov c}-\tfrac{1}{2}D^{\un b}D^{\un c}D^{\un d}F^{\un a\ov b\ov c}-2D^{\un b}D^{\un d}D^{\un a}F^{\un c\ov b\ov c}+D^{\un b}D^{\un d}D^{\un c}F^{\un a\ov b\ov c}-D^{\un c}D^{\un b}D^{\un a}F^{\un d\ov b\ov c}+\tfrac{1}{2}D^{\un c}D^{\un b}D^{\un d}F^{\un a\ov b\ov c}+2D^{\un c}D^{\un d}D^{\un a}F^{\un b\ov b\ov c}-D^{\un c}D^{\un d}D^{\un b}F^{\un a\ov b\ov c}\big)+D_{\un b}D_{\ov c}D_{\un c}F^{\un a\ov a}{}_{\ov d}\big(-2G^{\ov c\ov b\un b\ov d\un c}+2\tilde G^{\ov b\ov d\un b\ov c\un c}-2\tilde G^{\ov b\ov d\un c\ov c\un b}-G^{\un b\ov b\ov d\ov c\un c}+G^{\un c\ov b\ov d\ov c\un b}-G^{\un b\ov c\un c\ov b\ov d}+G^{\un c\ov c\un b\ov b\ov d}\big)+D_{\un b}D_{\ov c}D^{\un a}F_{\un c}{}^{\ov a}{}_{\ov d}\big(-4\tilde G^{\ov b\ov d\un b\ov c\un c}+4\tilde G^{\ov b\ov d\un c\ov c\un b}+2G^{\un b\ov b\ov d\ov c\un c}-2G^{\un c\ov b\ov d\ov c\un b}+2G^{\un b\ov c\un c\ov b\ov d}-2G^{\un c\ov c\un b\ov b\ov d}\big)+G_{\ov c}{}^{\ov b}{}_{\ov d\ov e\un b}\big(-2D^{\ov c}D^{\ov e}D^{\un a}F^{\un b\ov a\ov d}+D^{\ov c}D^{\ov e}D^{\un b}F^{\un a\ov a\ov d}-3D^{\ov e}D^{\ov c}D^{\un a}F^{\un b\ov a\ov d}+\tfrac{3}{2}D^{\ov e}D^{\ov c}D^{\un b}F^{\un a\ov a\ov d}+4D^{\un b}D^{\ov c}D^{\ov e}F^{\un a\ov a\ov d}+4D^{\un b}D^{\ov e}D^{\ov c}F^{\un a\ov a\ov d}\big)+G_{\ov c\ov d}{}^{\ov a}{}_{\ov e\un b}\big(-2D^{\ov c}D^{\un a}D^{\ov e}F^{\un b\ov b\ov d}+D^{\ov c}D^{\un b}D^{\ov e}F^{\un a\ov b\ov d}-3D^{\ov e}D^{\un a}D^{\ov c}F^{\un b\ov b\ov d}+\tfrac{3}{2}D^{\ov e}D^{\un b}D^{\ov c}F^{\un a\ov b\ov d}-4D^{\un a}D^{\ov c}D^{\ov e}F^{\un b\ov b\ov d}-4D^{\un a}D^{\ov e}D^{\ov c}F^{\un b\ov b\ov d}\big)+G_{\ov c\ov d\un b}{}^{\ov a}{}_{\un c}\big(-D^{\ov c}D^{\un b}D^{\un a}F^{\un c\ov b\ov d}+\tfrac{1}{2}D^{\ov c}D^{\un b}D^{\un c}F^{\un a\ov b\ov d}+2D^{\ov c}D^{\un c}D^{\un a}F^{\un b\ov b\ov d}-D^{\ov c}D^{\un c}D^{\un b}F^{\un a\ov b\ov d}-4D^{\un a}D^{\un b}D^{\ov c}F^{\un c\ov b\ov d}+2D^{\un a}D^{\un c}D^{\ov c}F^{\un b\ov b\ov d}\big)+G_{\un b}{}^{\ov b}{}_{\un c\ov c\un d}\big(\tfrac{1}{2}D^{\un b}D^{\un c}D^{\un a}F^{\un d\ov a\ov c}-2D^{\un b}D^{\un d}D^{\un a}F^{\un c\ov a\ov c}+D^{\un b}D^{\un d}D^{\un c}F^{\un a\ov a\ov c}-\tfrac{1}{2}D^{\un c}D^{\un b}D^{\un a}F^{\un d\ov a\ov c}+2D^{\un c}D^{\un d}D^{\un a}F^{\un b\ov a\ov c}-D^{\un c}D^{\un d}D^{\un b}F^{\un a\ov a\ov c}\big)+F^{\ov a\un a}{}_{\un b}\big(D_{\un c}D^{\ov b}F_{\un d\ov c\ov d}\{-\tfrac{1}{2}D^{\un c}D^{\un d}F^{\un b\ov c\ov d}+\tfrac{1}{2}D^{\un d}D^{\un c}F^{\un b\ov c\ov d}\}+2D^{\ov b}D_{\ov c}F_{\un c\ov d\ov e}D^{\un c}D^{\ov c}F^{\un b\ov d\ov e}+\tfrac{1}{2}D_{\un c}D^{\ov b}F^{\un c}{}_{\ov c\ov d}D_{\un d}D^{\un d}F^{\un b\ov c\ov d}+\tfrac{1}{2}D_{\ov c}D^{\ov b}F_{\un c\ov d\ov e}D^{\ov c}D^{\un c}F^{\un b\ov d\ov e}\big)+D_{\un b}D^{\un a}D_{\ov c}F_{\un c}{}^{\ov b}{}_{\ov d}\big(-2\tilde G^{\ov d\ov a\un b\ov c\un c}+2G^{\un b\ov d\ov a\ov c\un c}-2G^{\un c\ov d\ov a\ov c\un b}+2G^{\un b\ov c\un c\ov d\ov a}-2G^{\un c\ov c\un b\ov d\ov a}\big)+D_{\un b}D_{\un c}D_{\ov c}F^{\un a\ov b}{}_{\ov d}\big(2G^{\ov c\ov a\un b\ov d\un c}-G^{\un b\ov d\ov a\ov c\un c}+G^{\un c\ov d\ov a\ov c\un b}-G^{\un b\ov c\un c\ov d\ov a}+G^{\un c\ov c\un b\ov d\ov a}\big)+G_{\ov c}{}^{\ov b}{}_{\un b\ov d\un c}\big(-\tfrac{1}{2}D^{\ov c}D^{\un b}D^{\un a}F^{\un c\ov a\ov d}+2D^{\ov c}D^{\un c}D^{\un a}F^{\un b\ov a\ov d}-D^{\ov c}D^{\un c}D^{\un b}F^{\un a\ov a\ov d}-2D^{\un a}D^{\un b}D^{\ov c}F^{\un c\ov a\ov d}+4D^{\un a}D^{\un c}D^{\ov c}F^{\un b\ov a\ov d}\big)+G_{\ov c}{}^{\ov a}{}_{\un b}\big(2D_{\un c}D^{\un b}D^{\un a}F^{\un c\ov b\ov c}-D_{\un c}D^{\un b}D^{\un c}F^{\un a\ov b\ov c}-D_{\un c}D^{\un c}D^{\un a}F^{\un b\ov b\ov c}+\tfrac{1}{2}D_{\un c}D^{\un c}D^{\un b}F^{\un a\ov b\ov c}\big)+G_{\un b}{}^{\ov b}{}_{\un c\ov c\ov d}\big(D^{\un b}D^{\un a}D^{\ov a}F^{\un c\ov c\ov d}-\tfrac{1}{2}D^{\un b}D^{\un c}D^{\ov a}F^{\un a\ov c\ov d}-D^{\un c}D^{\un a}D^{\ov a}F^{\un b\ov c\ov d}+\tfrac{1}{2}D^{\un c}D^{\un b}D^{\ov a}F^{\un a\ov c\ov d}\big)+D_{\un b}D_{\un c}D_{\ov c}F^{\un a\ov a}{}_{\ov d}\big(-2G^{\ov c\ov d\un c\ov b\un b}-2\tilde G^{\ov b\ov d\un b\ov c\un c}-2\tilde G^{\ov b\ov d\un c\ov c\un b}\big)+G^{\ov b}{}_{\ov c\ov d\ov e\un b}\big(-\tfrac{3}{2}D^{\ov e}D^{\un a}D^{\ov a}F^{\un b\ov c\ov d}+\tfrac{3}{4}D^{\ov e}D^{\un b}D^{\ov a}F^{\un a\ov c\ov d}-2D^{\un a}D^{\ov e}D^{\ov a}F^{\un b\ov c\ov d}\big)+G^{\ov b}{}_{\ov c\un b}\big(2D_{\un c}D^{\un b}D^{\un a}F^{\un c\ov a\ov c}-D_{\un c}D^{\un b}D^{\un c}F^{\un a\ov a\ov c}-\tfrac{1}{2}D_{\un c}D^{\un c}D^{\un a}F^{\un b\ov a\ov c}\big)+D^{\un a}D_{\un b}D_{\ov c}F_{\un c}{}^{\ov b}{}_{\ov d}\big(-2\tilde G^{\ov d\ov a\un b\ov c\un c}+4\tilde G^{\ov d\ov a\un c\ov c\un b}\big)+D^{\un a}D_{\ov c}D_{\un b}F_{\un c}{}^{\ov b}{}_{\ov d}\big(2G^{\ov c\ov a\un b\ov d\un c}-4G^{\ov c\ov a\un c\ov d\un b}\big)-2F^{\ov b\un a}{}_{\un b}D_{\un c}D_{\ov c}F^{\un b}{}_{\ov d\ov e}D^{\ov c}D^{\ov a}F^{\un c\ov d\ov e}+4D_{\un b}D^{\un a}D_{\ov c}F_{\un c}{}^{\ov a}{}_{\ov d}\tilde G^{\ov b\ov d\un c\ov c\un b}+2D_{\un b}D_{\ov c}D^{\ov b}F^{\un a}{}_{\ov d\ov e}G^{\ov a\ov e\ov d\ov c\un b}\big]$\allowbreak\ 
$+D_{\un a}D_{\ov a}F_{\un b\ov b\ov c}\big[F_{\ov d}{}^{\un b}{}_{\un c}\big(F^{\un c}\{-\tfrac{1}{2}D^{\ov a}D^{\ov d}F^{\un a\ov b\ov c}-\tfrac{1}{2}D^{\ov d}D^{\ov a}F^{\un a\ov b\ov c}\}-F^{\ov a\un a}{}_{\un d}D^{\un c}D^{\ov d}F^{\un d\ov b\ov c}+F^{\ov a\un c}{}_{\un d}D^{\un a}D^{\ov d}F^{\un d\ov b\ov c}-F^{\ov d\un a}{}_{\un d}D^{\un c}D^{\ov a}F^{\un d\ov b\ov c}+F^{\ov d\un c}{}_{\un d}D^{\un a}D^{\ov a}F^{\un d\ov b\ov c}\big)+G^{\ov b}{}_{\un c}{}^{\ov c}{}_{\un d}\big(-D^{\un a}D^{\ov a}F^{\un b\un c\un d}-D^{\un a}D^{\un b}F^{\ov a\un c\un d}-2D^{\un a}D^{\un d}F^{\ov a\un b\un c}+D^{\un b}D^{\ov a}F^{\un a\un c\un d}+D^{\un b}D^{\un a}F^{\ov a\un c\un d}+2D^{\un b}D^{\un d}F^{\ov a\un a\un c}\big)+F_{\ov d}{}^{\un a\un b}\big(F_{\un c}\{\tfrac{3}{2}D^{\ov a}D^{\ov d}F^{\un c\ov b\ov c}+\tfrac{3}{2}D^{\ov d}D^{\ov a}F^{\un c\ov b\ov c}\}-F^{\ov a}{}_{\un c\un d}D^{\un d}D^{\ov d}F^{\un c\ov b\ov c}-F^{\ov d}{}_{\un c\un d}D^{\un d}D^{\ov a}F^{\un c\ov b\ov c}\big)+G^{\ov b\ov c}{}_{\ov d\un c}\big(-\tfrac{1}{2}D^{\un a}D^{\un b}F^{\un c\ov a\ov d}+D^{\un a}D^{\un c}F^{\un b\ov a\ov d}+\tfrac{1}{2}D^{\un b}D^{\un a}F^{\un c\ov a\ov d}-D^{\un b}D^{\un c}F^{\un a\ov a\ov d}\big)+G^{\ov c\un b}{}_{\ov d\un c}\big(2D^{\ov a}D^{\un a}F^{\un c\ov b\ov d}-4D^{\ov a}D^{\un c}F^{\un a\ov b\ov d}+4D^{\un a}D^{\ov a}F^{\un c\ov b\ov d}-12D^{\un c}D^{\ov a}F^{\un a\ov b\ov d}\big)+D_{\un c}F^{\un c\ov b}{}_{\ov d}\big(-G^{\ov a\ov d\un a\ov c\un b}+2G^{\ov a\ov d\un b\ov c\un a}-2\tilde G^{\ov c\ov d\un b\ov a\un a}\big)+G^{\ov b\un a}{}_{\ov d\un c}\big(2D^{\ov a}D^{\un b}F^{\un c\ov c\ov d}-4D^{\ov a}D^{\un c}F^{\un b\ov c\ov d}-6D^{\un c}D^{\ov a}F^{\un b\ov c\ov d}\big)+D^{\un a}F^{\un b}{}_{\un c\un d}\big(-4G^{\ov a\ov b\un c\ov c\un d}-\tilde G^{\ov c\ov b\un d\ov a\un c}\big)+D^{\un b}F^{\un a}{}_{\un c\un d}\big(4G^{\ov a\ov b\un c\ov c\un d}+\tilde G^{\ov c\ov b\un d\ov a\un c}\big)+D_{\un c}F^{\ov a}{}_{\un d}{}^{\un c}\big(-G^{\un a\ov b\un b\ov c\un d}+2G^{\un b\ov b\un a\ov c\un d}\big)+D_{\un c}F^{\un c\ov a}{}_{\ov d}\big(2G^{\ov d\ov b\un b\ov c\un a}+G^{\ov d\ov c\un a\ov b\un b}\big)+D^{\ov a}D_{\ov d}F_{\un c}{}^{\ov b\ov c}\big(-2G^{\ov d\un a\un b\un c}-\tfrac{1}{2}\tilde G^{\ov d\un b\un a\un c}\big)+D^{\un a}D_{\ov d}F_{\un c}{}^{\ov b\ov c}\big(\tfrac{3}{2}G^{\ov a\un b\ov d\un c}-G^{\ov a\un c\ov d\un b}\big)+D_{\un c}D_{\ov d}F^{\un b\ov b\ov c}\big(3G^{\ov a\un a\ov d\un c}-G^{\ov a\un c\ov d\un a}\big)+D_{\un c}D_{\ov d}F^{\un c\ov b\ov c}\big(G^{\ov a\un a\ov d\un b}-\tfrac{1}{2}G^{\ov a\un b\ov d\un a}\big)+D_{\ov d}D^{\ov a}F_{\un c}{}^{\ov b\ov c}\big(-2G^{\ov d\un a\un b\un c}-\tfrac{1}{2}\tilde G^{\ov d\un b\un a\un c}\big)+D_{\ov d}D_{\ov e}F^{\un a\ov b\ov c}\big(-2G^{\ov a\ov d\ov e\un b}+\tfrac{3}{2}G^{\ov a\ov e\ov d\un b}\big)+G^{\ov c}{}_{\ov d}{}^{\ov a}{}_{\un c}\big(-2D^{\un a}D^{\un c}F^{\un b\ov b\ov d}+2D^{\un b}D^{\un c}F^{\un a\ov b\ov d}\big)+G_{\ov d}{}^{\ov b\un a\ov c}{}_{\un c}\big(4D^{\ov a}F^{\ov d\un b\un c}+7D^{\ov d}F^{\ov a\un b\un c}\big)+G_{\ov d}{}^{\ov c\un b\ov b}{}_{\un c}\big(4D^{\ov a}F^{\ov d\un a\un c}+7D^{\ov d}F^{\ov a\un a\un c}\big)+G^{\ov c}{}_{\un c\ov d}{}^{\un a}\big(8D^{\un b}D^{\ov a}F^{\un c\ov b\ov d}-2D^{\un c}D^{\ov a}F^{\un b\ov b\ov d}\big)+G^{\un a\ov b}{}_{\un c}{}^{\ov c}{}_{\un d}\big(-2D^{\ov a}F^{\un b\un c\un d}-2D^{\un d}F^{\ov a\un b\un c}\big)+G^{\un b\ov b}{}_{\un c}{}^{\ov c}{}_{\un d}\big(2D^{\ov a}F^{\un a\un c\un d}+2D^{\un d}F^{\ov a\un a\un c}\big)+G^{\un b}{}_{\un c}\big(\tfrac{5}{16}D^{\un a}D^{\ov a}F^{\un c\ov b\ov c}-\tfrac{3}{4}D^{\un c}D^{\ov a}F^{\un a\ov b\ov c}\big)-2D^{\ov a}F^{\ov b\un b}{}_{\un c}G^{\ov c\un a\un c}-2D^{\ov a}F^{\ov c\un a}{}_{\un c}G^{\ov b\un b\un c}+D_{\un c}F^{\un c\ov c}{}_{\ov d}\tilde G^{\ov d\ov b\un a\ov a\un b}-2D^{\ov a}D^{\ov b}F^{\un b}{}_{\ov d\ov e}G^{\ov d\ov e\ov c\un a}-2D^{\ov a}D^{\ov c}F^{\un a}{}_{\ov d\ov e}G^{\ov d\ov e\ov b\un b}+4D^{\ov a}D_{\ov d}F^{\un b\ov c}{}_{\ov e}G^{\ov b\ov e\ov d\un a}-4D^{\un a}D^{\ov a}F_{\un c}{}^{\ov b}{}_{\ov d}G^{\ov c\un c\ov d\un b}-D^{\un a}D_{\un c}F_{\un d}{}^{\ov b\ov c}G^{\ov a\un c\un b\un d}+D^{\un b}D_{\un c}F_{\un d}{}^{\ov b\ov c}G^{\ov a\un c\un a\un d}+3D^{\un b}D_{\ov d}F_{\un c}{}^{\ov b\ov c}G^{\ov a\un c\ov d\un a}+\tfrac{1}{2}D_{\un c}D^{\ov a}F^{\un b\ov b\ov c}G^{\un a\un c}-\tfrac{1}{4}D_{\un c}D^{\ov a}F^{\un c\ov b\ov c}G^{\un a\un b}-2D_{\un c}D^{\ov a}F^{\un c\ov b}{}_{\ov d}G^{\ov c\un b\ov d\un a}-4D_{\un c}D^{\ov a}F^{\un c\ov c}{}_{\ov d}G^{\ov b\un a\ov d\un b}-\tfrac{11}{2}D_{\un c}D_{\ov d}F^{\un a\ov b\ov c}G^{\ov a\un b\ov d\un c}+3D_{\ov d}D^{\ov a}F^{\un a\ov b}{}_{\ov e}G^{\ov c\ov e\ov d\un b}-\tfrac{11}{2}D_{\ov d}D^{\ov a}F^{\un b\ov b}{}_{\ov e}G^{\ov c\ov e\ov d\un a}-\tfrac{11}{4}D_{\ov d}D_{\ov e}F^{\un b\ov b\ov c}G^{\ov a\ov e\ov d\un a}\big]$\allowbreak\ 
$+G_{\ov a\un a\ov b\un b}\big[D_{\ov c}F_{\ov d}{}^{\un a}{}_{\un c}\big(2D^{\ov c}D^{\ov d}D^{\un b}F^{\un c\ov a\ov b}-D^{\ov c}D^{\ov d}D^{\un c}F^{\un b\ov a\ov b}+2D^{\ov c}D^{\un b}D^{\ov d}F^{\un c\ov a\ov b}-D^{\ov c}D^{\un c}D^{\ov d}F^{\un b\ov a\ov b}+4D^{\un b}D^{\ov c}D^{\ov d}F^{\un c\ov a\ov b}\big)+D_{\ov c}D_{\ov d}F_{\un c}{}^{\ov a\ov b}\big(D^{\ov c}D^{\ov d}F^{\un a\un b\un c}+2D^{\ov c}D^{\un a}F^{\ov d\un b\un c}+D^{\ov c}D^{\un c}F^{\ov d\un a\un b}-4D^{\un b}D^{\ov c}F^{\ov d\un a\un c}+4D^{\un c}D^{\ov c}F^{\ov d\un a\un b}\big)+D_{\un c}F_{\ov c}{}^{\un a\un c}\big(2D_{\un d}D^{\ov c}D^{\un b}F^{\un d\ov a\ov b}-D_{\un d}D^{\ov c}D^{\un d}F^{\un b\ov a\ov b}+2D_{\un d}D^{\un b}D^{\ov c}F^{\un d\ov a\ov b}-D_{\un d}D^{\un d}D^{\ov c}F^{\un b\ov a\ov b}\big)+D_{\un c}D^{\un b}F_{\un d}{}^{\ov b}{}_{\ov c}\big(-2D^{\un c}D^{\un a}F^{\un d\ov a\ov c}+2D^{\un c}D^{\un d}F^{\un a\ov a\ov c}+2D^{\un d}D^{\un a}F^{\un c\ov a\ov c}-2D^{\un d}D^{\un c}F^{\un a\ov a\ov c}\big)+D_{\un c}D_{\ov c}F^{\un c\ov a\ov b}\big(D_{\un d}D^{\ov c}F^{\un a\un b\un d}+2D_{\un d}D^{\un a}F^{\ov c\un b\un d}+D_{\un d}D^{\un d}F^{\ov c\un a\un b}\big)+D_{\un c}D^{\un b}F^{\un c\ov b}{}_{\ov c}\big(2D_{\un d}D^{\un a}F^{\un d\ov a\ov c}-2D_{\un d}D^{\un d}F^{\un a\ov a\ov c}\big)+D_{\un c}D_{\un d}F^{\un a\ov a}{}_{\ov c}\big(-\tfrac{1}{2}D^{\un c}D^{\un d}F^{\un b\ov b\ov c}+\tfrac{1}{2}D^{\un d}D^{\un c}F^{\un b\ov b\ov c}\big)+D_{\ov c}D^{\un b}F_{\un c}{}^{\ov b}{}_{\ov d}\big(2D^{\ov c}D^{\un a}F^{\un c\ov a\ov d}-2D^{\ov c}D^{\un c}F^{\un a\ov a\ov d}\big)+4D_{\ov c}F_{\ov d}{}^{\un b}{}_{\un c}D^{\un c}D^{\ov c}D^{\ov d}F^{\un a\ov a\ov b}-D^{\ov a}D_{\ov c}F^{\un a}{}_{\ov d\ov e}D^{\ov b}D^{\ov c}F^{\un b\ov d\ov e}+2D^{\ov a}D_{\ov c}F^{\un b}{}_{\ov d\ov e}D^{\ov b}D^{\ov c}F^{\un a\ov d\ov e}+\tfrac{1}{2}D_{\un c}D^{\un c}F^{\un a\ov a}{}_{\ov c}D_{\un d}D^{\un d}F^{\un b\ov b\ov c}-\tfrac{3}{2}D_{\ov c}D^{\ov a}F^{\un a}{}_{\ov d\ov e}D^{\ov c}D^{\ov b}F^{\un b\ov d\ov e}+3D_{\ov c}D^{\ov a}F^{\un b}{}_{\ov d\ov e}D^{\ov c}D^{\ov b}F^{\un a\ov d\ov e}+\tfrac{1}{2}D_{\ov c}D_{\un c}F^{\un a\ov a}{}_{\ov d}D^{\ov c}D^{\un c}F^{\un b\ov b\ov d}-4D_{\ov c}D_{\ov d}F^{\un a\ov a}{}_{\ov e}D^{\ov c}D^{\ov d}F^{\un b\ov b\ov e}+8D_{\ov c}D_{\ov d}F^{\un a\ov b}{}_{\ov e}D^{\ov c}D^{\ov d}F^{\un b\ov a\ov e}\big]$\allowbreak\ 
$+G_{\ov a\ov b\un a\ov c\un b}\big[F_{\un c}\big(-D^{\un a}D^{\ov a}D^{\un b}F^{\un c\ov b\ov c}+\tfrac{1}{2}D^{\un a}D^{\ov a}D^{\un c}F^{\un b\ov b\ov c}-D^{\un a}D^{\un b}D^{\ov a}F^{\un c\ov b\ov c}+\tfrac{1}{2}D^{\un a}D^{\un c}D^{\ov a}F^{\un b\ov b\ov c}+D^{\un b}D^{\un a}D^{\ov a}F^{\un c\ov b\ov c}-\tfrac{1}{2}D^{\un b}D^{\un c}D^{\ov a}F^{\un a\ov b\ov c}\big)+F^{\un a}{}_{\un c\un d}\big(D^{\un c}D^{\ov a}D^{\un b}F^{\un d\ov b\ov c}-\tfrac{1}{2}D^{\un c}D^{\ov a}D^{\un d}F^{\un b\ov b\ov c}+D^{\un c}D^{\un b}D^{\ov a}F^{\un d\ov b\ov c}-\tfrac{1}{2}D^{\un c}D^{\un d}D^{\ov a}F^{\un b\ov b\ov c}\big)+F_{\ov d}{}^{\un b}{}_{\un c}\big(-D^{\ov a}D^{\un a}D^{\ov d}F^{\un c\ov b\ov c}+2D^{\ov a}D^{\un c}D^{\ov d}F^{\un a\ov b\ov c}+4D^{\un c}D^{\ov a}D^{\ov d}F^{\un a\ov b\ov c}+4D^{\un c}D^{\ov d}D^{\ov a}F^{\un a\ov b\ov c}\big)+F^{\un a}\big(-3D_{\un c}D^{\ov a}D^{\un b}F^{\un c\ov b\ov c}+\tfrac{3}{2}D_{\un c}D^{\ov a}D^{\un c}F^{\un b\ov b\ov c}-3D_{\un c}D^{\un b}D^{\ov a}F^{\un c\ov b\ov c}+\tfrac{3}{2}D_{\un c}D^{\un c}D^{\ov a}F^{\un b\ov b\ov c}\big)+F^{\un b}{}_{\un c\un d}\big(-D^{\un c}D^{\un a}D^{\ov a}F^{\un d\ov b\ov c}+\tfrac{1}{2}D^{\un c}D^{\un d}D^{\ov a}F^{\un a\ov b\ov c}\big)+D^{\ov a}F_{\ov d}{}^{\un b}{}_{\un c}\big(-2D^{\ov d}D^{\un a}F^{\un c\ov b\ov c}+D^{\ov d}D^{\un c}F^{\un a\ov b\ov c}\big)+D^{\un b}F_{\ov d}{}^{\un a}{}_{\un c}\big(-6D^{\ov a}D^{\ov d}F^{\un c\ov b\ov c}-4D^{\ov d}D^{\ov a}F^{\un c\ov b\ov c}\big)+D_{\un c}F^{\ov a\un b\un c}\big(-4D_{\un d}D^{\un a}F^{\un d\ov b\ov c}+2D_{\un d}D^{\un d}F^{\un a\ov b\ov c}\big)+D_{\ov d}F^{\ov a\un b}{}_{\un c}\big(-4D^{\ov d}D^{\un a}F^{\un c\ov b\ov c}+2D^{\ov d}D^{\un c}F^{\un a\ov b\ov c}\big)+D_{\ov d}F^{\un a\un b}{}_{\un c}\big(2D^{\ov a}D^{\ov d}F^{\un c\ov b\ov c}+4D^{\ov d}D^{\ov a}F^{\un c\ov b\ov c}\big)+F^{\un b}\big(3D_{\un c}D^{\un a}D^{\ov a}F^{\un c\ov b\ov c}-\tfrac{3}{2}D_{\un c}D^{\un c}D^{\ov a}F^{\un a\ov b\ov c}\big)+4D_{\un c}F^{\un a\un b\un c}D_{\un d}D^{\ov a}F^{\un d\ov b\ov c}\big]$\allowbreak\ 
$+F_{\ov a\un a\un b}\big[G^{\un b}{}_{\ov b}{}^{\un a}{}_{\ov c\un c}\big(2D_{\un d}D^{\ov a}D^{\un c}F^{\un d\ov b\ov c}-D_{\un d}D^{\ov a}D^{\un d}F^{\un c\ov b\ov c}+2D_{\un d}D^{\un c}D^{\ov a}F^{\un d\ov b\ov c}-D_{\un d}D^{\un d}D^{\ov a}F^{\un c\ov b\ov c}\big)+G_{\un c\ov b\un d\ov c}{}^{\un a}\big(-2D^{\un c}D^{\un b}D^{\ov a}F^{\un d\ov b\ov c}+D^{\un c}D^{\un d}D^{\ov a}F^{\un b\ov b\ov c}+2D^{\un d}D^{\un b}D^{\ov a}F^{\un c\ov b\ov c}-D^{\un d}D^{\un c}D^{\ov a}F^{\un b\ov b\ov c}\big)+D_{\ov b}D_{\ov c}F^{\un b}{}_{\ov d\ov e}\big(2F^{\ov a\un a}{}_{\un c}D^{\ov b}D^{\ov c}F^{\un c\ov d\ov e}+\tfrac{3}{2}F^{\ov b\un a}{}_{\un c}D^{\ov a}D^{\ov c}F^{\un c\ov d\ov e}+\tfrac{3}{2}F^{\ov c\un a}{}_{\un c}D^{\ov a}D^{\ov b}F^{\un c\ov d\ov e}\big)+D^{\ov a}D_{\ov b}D_{\ov c}F^{\un a}{}_{\ov d\ov e}\big(-\tfrac{3}{2}G^{\ov b\ov e\ov d\ov c\un b}-\tfrac{3}{2}G^{\ov c\ov e\ov d\ov b\un b}\big)+D^{\un b}D^{\ov a}D_{\ov b}F_{\un c\ov c\ov d}\big(G^{\un c\ov d\ov c\ov b\un a}+G^{\un c\ov b\un a\ov d\ov c}\big)+D_{\un c}D^{\ov a}D_{\ov b}F^{\un b}{}_{\ov c\ov d}\big(-G^{\un c\ov d\ov c\ov b\un a}-G^{\un c\ov b\un a\ov d\ov c}\big)+D_{\un c}D^{\ov a}D_{\ov b}F^{\un c}{}_{\ov c\ov d}\big(G^{\un b\ov d\ov c\ov b\un a}+G^{\un b\ov b\un a\ov d\ov c}\big)+G_{\ov b\ov c}{}^{\un a}\big(2D_{\un c}D^{\un b}D^{\ov a}F^{\un c\ov b\ov c}-D_{\un c}D^{\un c}D^{\ov a}F^{\un b\ov b\ov c}\big)+\tilde G_{\ov b\ov c}{}^{\un a}{}_{\ov d\un c}\big(-2D^{\un b}D^{\ov d}D^{\ov a}F^{\un c\ov b\ov c}+2D^{\un c}D^{\ov d}D^{\ov a}F^{\un b\ov b\ov c}\big)-F_{\ov b}{}^{\un b}{}_{\un c}D_{\ov c}D^{\ov a}F^{\un c}{}_{\ov d\ov e}D^{\ov c}D^{\ov b}F^{\un a\ov d\ov e}+D_{\ov b}D^{\ov a}D_{\ov c}F^{\un b}{}_{\ov d\ov e}G^{\ov b\ov e\ov d\ov c\un a}\big]$\allowbreak\ 
$+G_{\un a\un b}\big[D_{\un c}D^{\un a}F_{\un d\ov a\ov b}\big(-\tfrac{1}{4}D^{\un c}D^{\un b}F^{\un d\ov a\ov b}+\tfrac{1}{4}D^{\un c}D^{\un d}F^{\un b\ov a\ov b}+\tfrac{1}{4}D^{\un d}D^{\un b}F^{\un c\ov a\ov b}-\tfrac{1}{4}D^{\un d}D^{\un c}F^{\un b\ov a\ov b}\big)+D_{\un c}D^{\un a}F^{\un c}{}_{\ov a\ov b}\big(\tfrac{1}{4}D_{\un d}D^{\un b}F^{\un d\ov a\ov b}-\tfrac{1}{4}D_{\un d}D^{\un d}F^{\un b\ov a\ov b}\big)+D_{\un c}D_{\un d}F^{\un a}{}_{\ov a\ov b}\big(-\tfrac{1}{16}D^{\un c}D^{\un d}F^{\un b\ov a\ov b}+\tfrac{1}{16}D^{\un d}D^{\un c}F^{\un b\ov a\ov b}\big)+D_{\un c}D_{\ov a}F_{\ov b}{}^{\un a}{}_{\un d}\big(-\tfrac{1}{2}D^{\un c}D^{\ov a}F^{\ov b\un b\un d}+\tfrac{1}{2}D^{\un d}D^{\ov a}F^{\ov b\un b\un c}\big)+D_{\ov a}D^{\un a}F_{\un c\ov b\ov c}\big(\tfrac{1}{4}D^{\ov a}D^{\un b}F^{\un c\ov b\ov c}-\tfrac{1}{4}D^{\ov a}D^{\un c}F^{\un b\ov b\ov c}\big)+\tfrac{1}{16}D_{\un c}D^{\un c}F^{\un a}{}_{\ov a\ov b}D_{\un d}D^{\un d}F^{\un b\ov a\ov b}+\tfrac{1}{2}D_{\un c}D_{\ov a}F_{\ov b}{}^{\un a\un c}D_{\un d}D^{\ov a}F^{\ov b\un b\un d}+\tfrac{1}{16}D_{\ov a}D_{\un c}F^{\un a}{}_{\ov b\ov c}D^{\ov a}D^{\un c}F^{\un b\ov b\ov c}-\tfrac{3}{16}D_{\ov a}D_{\ov b}F^{\un a}{}_{\ov c\ov d}D^{\ov a}D^{\ov b}F^{\un b\ov c\ov d}+\tfrac{1}{2}D_{\ov a}D_{\ov b}F_{\ov c}{}^{\un a}{}_{\un c}D^{\ov a}D^{\ov b}F^{\ov c\un b\un c}\big]$\allowbreak\ 
$+\tilde G_{\ov a\ov b\un a\ov c\un b}\big[F_{\un c}\big(-\tfrac{1}{2}D^{\un a}D^{\un b}D^{\ov c}F^{\un c\ov a\ov b}+\tfrac{1}{4}D^{\un a}D^{\un c}D^{\ov c}F^{\un b\ov a\ov b}+\tfrac{1}{2}D^{\un b}D^{\un a}D^{\ov c}F^{\un c\ov a\ov b}-\tfrac{1}{4}D^{\un b}D^{\un c}D^{\ov c}F^{\un a\ov a\ov b}\big)+F^{\un a}{}_{\un c\un d}\big(\tfrac{1}{2}D^{\un c}D^{\un b}D^{\ov c}F^{\un d\ov a\ov b}-\tfrac{1}{4}D^{\un c}D^{\un d}D^{\ov c}F^{\un b\ov a\ov b}\big)+F^{\un b}{}_{\un c\un d}\big(-\tfrac{1}{2}D^{\un c}D^{\un a}D^{\ov c}F^{\un d\ov a\ov b}+\tfrac{1}{4}D^{\un c}D^{\un d}D^{\ov c}F^{\un a\ov a\ov b}\big)+D^{\un b}F_{\ov d}{}^{\un a}{}_{\un c}\big(-2D^{\ov c}D^{\ov d}F^{\un c\ov a\ov b}-2D^{\ov d}D^{\ov c}F^{\un c\ov a\ov b}\big)+F^{\un a}\big(-\tfrac{3}{2}D_{\un c}D^{\un b}D^{\ov c}F^{\un c\ov a\ov b}+\tfrac{3}{4}D_{\un c}D^{\un c}D^{\ov c}F^{\un b\ov a\ov b}\big)+F^{\un b}\big(\tfrac{3}{2}D_{\un c}D^{\un a}D^{\ov c}F^{\un c\ov a\ov b}-\tfrac{3}{4}D_{\un c}D^{\un c}D^{\ov c}F^{\un a\ov a\ov b}\big)+D_{\un c}F^{\un a\un b\un c}D_{\un d}D^{\ov c}F^{\un d\ov a\ov b}+D_{\ov d}F^{\un a\un b}{}_{\un c}D^{\ov d}D^{\ov c}F^{\un c\ov a\ov b}\big]$\allowbreak\ 
$+G_{\ov a\un a\un b}\big[D_{\un c}F_{\ov b}{}^{\un a}{}_{\un d}\big(-D^{\un c}D^{\ov a}F^{\ov b\un b\un d}-D^{\un c}D^{\ov b}F^{\ov a\un b\un d}+D^{\un d}D^{\ov a}F^{\ov b\un b\un c}+D^{\un d}D^{\ov b}F^{\ov a\un b\un c}\big)+D_{\ov b}F_{\ov c}{}^{\un a}{}_{\un c}\big(D^{\ov a}D^{\ov b}F^{\ov c\un b\un c}+D^{\ov b}D^{\ov a}F^{\ov c\un b\un c}+D^{\ov b}D^{\ov c}F^{\ov a\un b\un c}\big)+D_{\un c}F^{\un c\ov a}{}_{\ov b}\big(D_{\un d}D^{\un a}F^{\ov b\un b\un d}+\tfrac{1}{2}D_{\un d}D^{\un d}F^{\ov b\un a\un b}\big)+D_{\un c}F_{\ov b}{}^{\un a\un c}\big(D_{\un d}D^{\ov a}F^{\ov b\un b\un d}+D_{\un d}D^{\ov b}F^{\ov a\un b\un d}\big)+D_{\un c}F_{\ov b}{}^{\un b\un c}\big(-D_{\un d}D^{\un a}F^{\un d\ov a\ov b}+\tfrac{1}{2}D_{\un d}D^{\un d}F^{\un a\ov a\ov b}\big)+D_{\ov b}F_{\ov c}{}^{\un b}{}_{\un c}\big(-D^{\ov b}D^{\un a}F^{\un c\ov a\ov c}+\tfrac{1}{2}D^{\ov b}D^{\un c}F^{\un a\ov a\ov c}\big)\big]$\allowbreak\ 
$+G_{\ov a\ov b\ov c\un a}\big[D_{\un b}F^{\un b\ov c}{}_{\ov d}\big(-D_{\un c}D^{\un a}D^{\ov d}F^{\un c\ov a\ov b}+\tfrac{1}{2}D_{\un c}D^{\un c}D^{\ov d}F^{\un a\ov a\ov b}\big)+D_{\un b}F_{\ov d}{}^{\un a}{}_{\un c}\big(D^{\un b}D^{\ov d}D^{\ov c}F^{\un c\ov a\ov b}-D^{\un c}D^{\ov d}D^{\ov c}F^{\un b\ov a\ov b}\big)+D_{\un b}D_{\ov d}F^{\un b\ov a\ov b}\big(D_{\un c}D^{\un a}F^{\un c\ov c\ov d}-\tfrac{1}{2}D_{\un c}D^{\un c}F^{\un a\ov c\ov d}\big)+D_{\ov d}D_{\ov e}F_{\un b}{}^{\ov a\ov b}\big(D^{\ov d}D^{\un a}F^{\un b\ov c\ov e}-\tfrac{1}{2}D^{\ov d}D^{\un b}F^{\un a\ov c\ov e}\big)-D_{\un b}F_{\ov d}{}^{\un a\un b}D_{\un c}D^{\ov d}D^{\ov c}F^{\un c\ov a\ov b}-D_{\ov d}F_{\ov e}{}^{\un a}{}_{\un b}D^{\ov d}D^{\ov e}D^{\ov c}F^{\un b\ov a\ov b}+2D_{\un b}D^{\ov c}F^{\un b\ov a}{}_{\ov d}D_{\un c}D^{\un a}F^{\un c\ov b\ov d}+2D_{\ov d}D^{\ov c}F_{\un b}{}^{\ov a}{}_{\ov e}D^{\ov d}D^{\un a}F^{\un b\ov b\ov e}\big]$\allowbreak\ 
$+G_{\un a\ov a\un b\ov b\un c}\big[D_{\un d}F_{\ov c}{}^{\un c\un d}\big(D^{\ov c}D^{\un a}F^{\un b\ov a\ov b}-2D^{\ov c}D^{\un b}F^{\un a\ov a\ov b}\big)+D_{\un d}D_{\ov c}F^{\un d\ov a\ov b}\big(2D^{\ov c}F^{\un a\un b\un c}+2D^{\un c}F^{\ov c\un a\un b}\big)+8D_{\ov c}F_{\ov d}{}^{\un a\un c}D^{\ov c}D^{\ov d}F^{\un b\ov a\ov b}-4D_{\ov c}F_{\ov d}{}^{\un b\un c}D^{\ov c}D^{\ov d}F^{\un a\ov a\ov b}\big]$\allowbreak\ 
$+F_{\un a}\big[D_{\un b}D_{\ov a}D_{\ov b}F^{\un a}{}_{\ov c\ov d}\big(-\tfrac{1}{2}G^{\ov a\ov d\ov c\ov b\un b}-\tfrac{1}{2}G^{\ov b\ov d\ov c\ov a\un b}\big)+D_{\un b}D_{\ov a}D_{\ov b}F^{\un b}{}_{\ov c\ov d}\big(-\tfrac{3}{2}G^{\ov a\ov d\ov c\ov b\un a}-\tfrac{3}{2}G^{\ov b\ov d\ov c\ov a\un a}\big)+D_{\ov a}D_{\ov b}F^{\un a}{}_{\ov c\ov d}D^{\ov a}D^{\ov b}F_{\un b}{}^{\ov c\ov d}F^{\un b}\big]$\allowbreak\ 
$+D_{\ov a}F_{\ov b\un a\un b}\big[G_{\un c}{}^{\un a}{}_{\un d}\big(-D^{\un b}D^{\ov a}F^{\ov b\un c\un d}+D^{\un c}D^{\ov a}F^{\ov b\un b\un d}\big)+D_{\un c}D^{\ov a}F^{\ov b}{}_{\un d}{}^{\un c}G^{\un b\un a\un d}\big]$\allowbreak\ 
$+G_{\ov a\un a\un b\un c}\big[-D^{\un c}D^{\un a}F^{\un b}{}_{\ov b\ov c}D_{\un d}D^{\ov a}F^{\un d\ov b\ov c}-D_{\ov b}D^{\ov a}F^{\un c}{}_{\ov c\ov d}D^{\ov b}D^{\un a}F^{\un b\ov c\ov d}\big]$\allowbreak\ 
$+\tfrac{1}{2}D_{\un a}F^{\un a}{}_{\ov a\ov b}D_{\un b}D^{\un b}F_{\un c\ov c\ov d}G^{\ov a\ov d\ov c\ov b\un c}$
\end{flushleft}

\paragraph*{Terms with 5 fluxes and 3 derivatives (3144 terms).}\nopagebreak
\begin{flushleft}\scriptsize
$D_{\un a}F_{\un b\ov a\ov b}\big[F_{\un c}\big(D^{\ov b}F^{\un a}{}_{\ov c\ov d}\{2D^{\ov a}F^{\un c\ov c\ov d}F^{\un b}-\tilde G^{\ov d\ov c\un c\ov a\un b}-G^{\un b\ov d\ov c\ov a\un c}+\tfrac{1}{4}G^{\un c\ov d\ov c\ov a\un b}-G^{\un b\ov a\un c\ov d\ov c}+\tfrac{1}{4}G^{\un c\ov a\un b\ov d\ov c}\}+D_{\ov c}F^{\un a\ov b}{}_{\ov d}\{-\tfrac{1}{2}F^{\ov c\un c}{}_{\un d}D^{\un d}F^{\un b\ov a\ov d}+8D^{\ov c}F^{\un c\ov a\ov d}F^{\un b}-4G^{\ov c\ov d\un c\ov a\un b}-4\tilde G^{\ov d\ov a\un c\ov c\un b}-4G^{\un b\ov d\ov a\ov c\un c}-3G^{\un b\ov c\un c\ov d\ov a}\}+D_{\ov c}F^{\un b\ov b}{}_{\ov d}\{-4D^{\ov c}F^{\un c\ov a\ov d}F^{\un a}-\tfrac{5}{2}G^{\ov c\ov a\un a\ov d\un c}-\tfrac{7}{2}G^{\ov c\ov a\un c\ov d\un a}+G^{\un a\ov d\ov a\ov c\un c}+G^{\un a\ov c\un c\ov d\ov a}\}+G^{\ov a}{}_{\un d\ov c}{}^{\un c}\{3D^{\un a}D^{\un b}F^{\un d\ov b\ov c}-3D^{\un a}D^{\un d}F^{\un b\ov b\ov c}+3D^{\un b}D^{\un d}F^{\un a\ov b\ov c}+\tfrac{3}{2}D^{\un d}D^{\un a}F^{\un b\ov b\ov c}-3D^{\un d}D^{\un b}F^{\un a\ov b\ov c}\}+G^{\ov b\un c}{}_{\ov c\un d}\{3D^{\un a}D^{\un b}F^{\un d\ov a\ov c}-3D^{\un a}D^{\un d}F^{\un b\ov a\ov c}+3D^{\un b}D^{\un d}F^{\un a\ov a\ov c}+\tfrac{3}{2}D^{\un d}D^{\un a}F^{\un b\ov a\ov c}-3D^{\un d}D^{\un b}F^{\un a\ov a\ov c}\}+D^{\ov b}F^{\un b}{}_{\ov c\ov d}\{-D^{\ov a}F^{\un c\ov c\ov d}F^{\un a}+2G^{\ov a\ov d\un c\ov c\un a}+\tfrac{1}{4}G^{\un a\ov d\ov c\ov a\un c}+\tfrac{1}{4}G^{\un a\ov a\un c\ov d\ov c}\}+D^{\un c}F_{\un d}{}^{\ov b}{}_{\ov c}\{-3F_{\ov d}{}^{\un a\un b}D^{\ov d}F^{\un d\ov a\ov c}+\tfrac{1}{2}G^{\un a\ov c\un d\ov a\un b}-\tfrac{7}{4}G^{\un b\ov c\un d\ov a\un a}+\tfrac{1}{2}G^{\un d\ov c\un b\ov a\un a}\}+D_{\un d}F^{\un b\ov b}{}_{\ov c}\{\tfrac{3}{2}F_{\ov d}{}^{\un a\un d}D^{\ov d}F^{\un c\ov a\ov c}-\tfrac{5}{4}G^{\un a\ov c\un c\ov a\un d}-\tfrac{3}{4}G^{\un c\ov c\un d\ov a\un a}+\tfrac{7}{4}G^{\un d\ov c\un c\ov a\un a}\}+D_{\un d}F^{\un d\ov a}{}_{\ov c}\{\tfrac{3}{2}G^{\un a\ov c\un c\ov b\un b}-3G^{\un b\ov c\un c\ov b\un a}-\tfrac{3}{4}G^{\un c\ov c\un a\ov b\un b}+\tfrac{3}{2}G^{\un c\ov c\un b\ov b\un a}\}+D_{\un d}F_{\ov c}{}^{\un a\un b}\{-3G^{\ov c\ov a\un d\ov b\un c}-3G^{\ov c\ov b\un c\ov a\un d}-\tfrac{3}{2}\tilde G^{\ov b\ov a\un c\ov c\un d}+\tfrac{3}{2}\tilde G^{\ov b\ov a\un d\ov c\un c}\}+D_{\un d}F_{\ov c}{}^{\un b\un d}\{3G^{\ov c\ov a\un a\ov b\un c}-6G^{\ov c\ov a\un c\ov b\un a}-\tfrac{3}{2}\tilde G^{\ov b\ov a\un a\ov c\un c}+\tfrac{3}{2}\tilde G^{\ov b\ov a\un c\ov c\un a}\}+G^{\ov a\un a}{}_{\ov c\un d}\{-\tfrac{3}{2}D^{\un b}D^{\un c}F^{\un d\ov b\ov c}+3D^{\un b}D^{\un d}F^{\un c\ov b\ov c}-\tfrac{1}{4}D^{\un c}D^{\un b}F^{\un d\ov b\ov c}-\tfrac{1}{4}D^{\un c}D^{\un d}F^{\un b\ov b\ov c}\}+G^{\ov a\un b}{}_{\ov c\un d}\{\tfrac{1}{2}D^{\un a}D^{\un c}F^{\un d\ov b\ov c}-D^{\un a}D^{\un d}F^{\un c\ov b\ov c}+\tfrac{1}{2}D^{\un d}D^{\un a}F^{\un c\ov b\ov c}-\tfrac{3}{4}D^{\un d}D^{\un c}F^{\un a\ov b\ov c}\}+D^{\un a}F_{\ov c}{}^{\un b}{}_{\un d}\{-3G^{\ov c\ov a\un d\ov b\un c}-\tfrac{3}{2}\tilde G^{\ov b\ov a\un c\ov c\un d}+\tfrac{3}{2}\tilde G^{\ov b\ov a\un d\ov c\un c}\}+D^{\un c}F_{\ov c}{}^{\un b}{}_{\un d}\{-\tfrac{1}{2}G^{\ov c\ov a\un d\ov b\un a}-\tfrac{1}{4}\tilde G^{\ov b\ov a\un a\ov c\un d}+\tfrac{1}{4}\tilde G^{\ov b\ov a\un d\ov c\un a}\}+D_{\un d}F^{\un d\ov b}{}_{\ov c}\{3G^{\un b\ov a\un c\ov c\un a}+\tfrac{3}{2}G^{\un c\ov a\un a\ov c\un b}-\tfrac{9}{4}G^{\un c\ov a\un b\ov c\un a}\}+D_{\ov c}F^{\un a\ov a}{}_{\ov d}\{-8G^{\ov c\ov b\un c\ov d\un b}+2\tilde G^{\ov b\ov d\un b\ov c\un c}+G^{\un c\ov c\un b\ov b\ov d}\}+D_{\ov c}F^{\un b\ov a}{}_{\ov d}\{\tfrac{5}{2}G^{\ov c\ov d\un a\ov b\un c}+\tfrac{7}{2}G^{\ov c\ov d\un c\ov b\un a}+2\tilde G^{\ov b\ov d\un c\ov c\un a}\}+D_{\ov c}F^{\un c\ov a}{}_{\ov d}\{6F^{\un a\un b}{}_{\un d}D^{\ov c}F^{\un d\ov b\ov d}+4G^{\ov c\ov d\un a\ov b\un b}-7G^{\ov c\ov d\un b\ov b\un a}\}+F^{\un b\ov b}{}_{\ov c}\{\tfrac{3}{2}F_{\ov d}{}^{\un a\un c}D_{\un d}D^{\ov d}F^{\un d\ov a\ov c}+\tfrac{1}{2}F_{\ov d}{}^{\un a}{}_{\un d}D^{\un d}D^{\ov d}F^{\un c\ov a\ov c}\}+D^{\ov a}F^{\un b}{}_{\ov c\ov d}\{2G^{\ov b\ov c\un a\ov d\un c}+\tilde G^{\ov d\ov c\un c\ov b\un a}\}+D^{\ov b}F^{\un c}{}_{\ov c\ov d}\{-\tfrac{3}{2}F^{\un a\un b}{}_{\un d}D^{\ov a}F^{\un d\ov c\ov d}+2\tilde G^{\ov d\ov c\un b\ov a\un a}\}+D^{\un a}F_{\un d}{}^{\ov a\ov b}\{-\tfrac{1}{8}G^{\un b\un c\un d}+\tfrac{1}{16}G^{\un c\un b\un d}\}+D^{\un b}F_{\un d}{}^{\ov b}{}_{\ov c}\{\tfrac{1}{2}G^{\un a\ov c\un c\ov a\un d}-6G^{\un d\ov c\un c\ov a\un a}\}+D_{\un d}F^{\un a\ov a\ov b}\{\tfrac{1}{4}G^{\un b\un c\un d}-\tfrac{1}{8}G^{\un c\un b\un d}\}+D_{\un d}F^{\un a\ov b}{}_{\ov c}\{2G^{\un b\ov c\un c\ov a\un d}-\tfrac{3}{4}G^{\un d\ov c\un c\ov a\un b}\}+D_{\ov c}F^{\un c\ov b}{}_{\ov d}\{-3G^{\un b\ov d\ov a\ov c\un a}+3G^{\un a\ov c\un b\ov d\ov a}\}+D_{\ov c}F_{\ov d}{}^{\un a\un b}\{\tfrac{3}{2}G^{\ov c\ov b\ov a\ov d\un c}+\tfrac{3}{2}G^{\ov d\ov b\ov a\ov c\un c}\}+D_{\ov c}F_{\ov d}{}^{\un b\un c}\{-\tfrac{1}{2}G^{\ov c\ov b\ov a\ov d\un a}-\tfrac{1}{2}G^{\ov d\ov b\ov a\ov c\un a}\}+D^{\un c}D_{\ov c}F_{\un d}{}^{\ov a\ov b}\{-\tfrac{1}{4}G^{\ov c\un a\un b\un d}-\tfrac{3}{4}G^{\ov c\un d\un a\un b}\}+D_{\un d}D^{\un c}F^{\un b\ov a}{}_{\ov c}\{-\tfrac{3}{4}G^{\ov b\un a\ov c\un d}+\tfrac{1}{4}G^{\ov b\un d\ov c\un a}\}+D_{\un d}D_{\ov c}F^{\un c\ov a\ov b}\{G^{\ov c\un a\un b\un d}+\tfrac{3}{2}G^{\ov c\un d\un a\un b}\}+G^{\ov a}{}_{\ov c\ov d}{}^{\un c}\{-\tfrac{3}{2}D^{\un a}D^{\ov d}F^{\un b\ov b\ov c}+3D^{\un b}D^{\ov d}F^{\un a\ov b\ov c}\}+G^{\ov b}{}_{\ov c\ov d}{}^{\un c}\{-\tfrac{3}{2}D^{\ov d}D^{\un a}F^{\un b\ov a\ov c}+3D^{\ov d}D^{\un b}F^{\un a\ov a\ov c}\}+G_{\ov c\ov d}{}^{\ov b\un a}\{D^{\un b}D^{\ov a}F^{\un c\ov c\ov d}-\tfrac{1}{4}D^{\un c}D^{\ov a}F^{\un b\ov c\ov d}\}+G_{\ov c}{}^{\ov a\un a}\{-6D^{\un b}F^{\un c\ov b\ov c}+\tfrac{15}{4}D^{\un c}F^{\un b\ov b\ov c}\}+G_{\ov c}{}^{\ov a\un b}\{\tfrac{3}{2}D^{\un a}F^{\un c\ov b\ov c}-\tfrac{9}{4}D^{\un c}F^{\un a\ov b\ov c}\}+G^{\ov a\un a}{}_{\ov c}{}^{\un c}\{-6D_{\un d}D^{\un b}F^{\un d\ov b\ov c}+\tfrac{15}{4}D_{\un d}D^{\un d}F^{\un b\ov b\ov c}\}+G^{\ov a\un b}{}_{\ov c}{}^{\un c}\{\tfrac{3}{2}D_{\un d}D^{\un a}F^{\un d\ov b\ov c}-\tfrac{9}{4}D_{\un d}D^{\un d}F^{\un a\ov b\ov c}\}+G^{\ov a}{}_{\un d\ov c}{}^{\un a}\{\tfrac{1}{2}D^{\un c}D^{\un b}F^{\un d\ov b\ov c}-\tfrac{1}{4}D^{\un c}D^{\un d}F^{\un b\ov b\ov c}\}+G^{\ov b\un c}{}_{\ov c}{}^{\un a}\{-3D_{\un d}D^{\un b}F^{\un d\ov a\ov c}+\tfrac{9}{4}D_{\un d}D^{\un d}F^{\un b\ov a\ov c}\}+G_{\ov c\un d}{}^{\un b\un c}\{\tfrac{1}{4}D^{\un a}D^{\ov c}F^{\un d\ov a\ov b}-D^{\un d}D^{\ov c}F^{\un a\ov a\ov b}\}+G^{\un c\ov b\un b}{}_{\ov c\un d}\{\tfrac{1}{2}D^{\un a}F^{\un d\ov a\ov c}-\tfrac{9}{4}D^{\un d}F^{\un a\ov a\ov c}\}+G^{\un c\ov b}{}_{\un d\ov c}{}^{\un a}\{\tfrac{1}{2}D^{\un b}F^{\un d\ov a\ov c}-\tfrac{1}{4}D^{\un d}F^{\un b\ov a\ov c}\}+G^{\un a}{}_{\un d}\{\tfrac{1}{8}D^{\un b}D^{\un c}F^{\un d\ov a\ov b}-\tfrac{1}{4}D^{\un b}D^{\un d}F^{\un c\ov a\ov b}\}+G^{\un b}{}_{\un d}\{-\tfrac{1}{16}D^{\un a}D^{\un c}F^{\un d\ov a\ov b}+\tfrac{1}{8}D^{\un a}D^{\un d}F^{\un c\ov a\ov b}\}+\tfrac{9}{16}F^{\un a\ov a\ov b}D_{\ov c}F^{\un b}{}_{\ov d\ov e}D^{\ov c}F^{\un c\ov d\ov e}+6F_{\ov c}{}^{\un a\un b}D^{\ov c}F_{\un d}{}^{\ov a}{}_{\ov d}D^{\un d}F^{\un c\ov b\ov d}-4D^{\ov a}F^{\un a}{}_{\ov c\ov d}G^{\ov b\ov c\un c\ov d\un b}+D^{\ov a}F^{\un c}{}_{\ov c\ov d}\tilde G^{\ov d\ov c\un a\ov b\un b}+\tfrac{3}{2}D^{\un a}F_{\un d}{}^{\ov b}{}_{\ov c}G^{\un d\ov c\un c\ov a\un b}+\tfrac{1}{2}D_{\un d}F_{\ov c}{}^{\un a\un c}G^{\ov c\ov a\un d\ov b\un b}+\tfrac{3}{2}D_{\un d}F_{\ov c}{}^{\un a\un d}G^{\ov c\ov a\un c\ov b\un b}-D_{\un d}F_{\ov c}{}^{\un b\un c}G^{\ov c\ov a\un d\ov b\un a}+\tfrac{1}{2}D_{\ov c}F^{\un a\ov a\ov b}G^{\ov c\un c\un b}-3D_{\ov c}F^{\un a\un b}{}_{\un d}G^{\ov c\ov b\un c\ov a\un d}+\tfrac{1}{2}D_{\ov c}F^{\un c\ov a\ov b}G^{\ov c\un a\un b}-\tfrac{1}{4}D^{\un a}D^{\ov a}F^{\un c}{}_{\ov c\ov d}G^{\ov c\ov d\ov b\un b}-2D^{\un b}D_{\ov c}F^{\un c\ov b}{}_{\ov d}G^{\ov a\ov d\ov c\un a}+D_{\un d}D^{\un b}F^{\un c\ov a}{}_{\ov c}G^{\ov b\un a\ov c\un d}-\tfrac{1}{2}D_{\un d}D^{\un c}F^{\un a\ov a}{}_{\ov c}G^{\ov b\un d\ov c\un b}-\tfrac{3}{2}D_{\un d}D^{\un d}F^{\un a\ov a}{}_{\ov c}G^{\ov b\un c\ov c\un b}+\tfrac{3}{2}D_{\un d}D_{\ov c}F^{\un d\ov a\ov b}G^{\ov c\un a\un b\un c}\big)+F_{\un c\ov c\ov d}\big(D_{\ov e}F^{\un c\ov a\ov d}\{7G^{\ov e\ov c\un a\ov b\un b}-17G^{\ov e\ov c\un b\ov b\un a}+10\tilde G^{\ov b\ov c\un a\ov e\un b}-6\tilde G^{\ov b\ov c\un b\ov e\un a}-3G^{\un b\ov b\ov c\ov e\un a}+3G^{\un a\ov e\un b\ov b\ov c}-3G^{\un b\ov e\un a\ov b\ov c}\}+D^{\ov b}F^{\un c\ov d}{}_{\ov e}\{-10G^{\ov a\ov c\un a\ov e\un b}-4\tilde G^{\ov e\ov c\un a\ov a\un b}+2G^{\un a\ov e\ov c\ov a\un b}-2G^{\un b\ov e\ov c\ov a\un a}+2G^{\un a\ov a\un b\ov e\ov c}-2G^{\un b\ov a\un a\ov e\ov c}\}+G^{\ov b\un b\ov c}{}_{\un d}\{-9D^{\un a}D^{\un c}F^{\un d\ov a\ov d}+\tfrac{9}{2}D^{\un a}D^{\un d}F^{\un c\ov a\ov d}-2D^{\un c}D^{\un a}F^{\un d\ov a\ov d}+3D^{\un c}D^{\un d}F^{\un a\ov a\ov d}-5D^{\un d}D^{\un a}F^{\un c\ov a\ov d}+15D^{\un d}D^{\un c}F^{\un a\ov a\ov d}\}+D^{\un c}F_{\un d}{}^{\ov b\ov c}\{-6G^{\un a\ov d\ov a\un b\un d}+G^{\un d\ov d\ov a\un a\un b}-17G^{\un d\ov a\un a\ov d\un b}+\tfrac{31}{2}G^{\un d\ov a\un b\ov d\un a}+13G^{\un d\ov d\un b\ov a\un a}\}+D_{\un d}F^{\un d\ov c\ov d}\{\tfrac{5}{8}F_{\ov e}{}^{\un a\un b}D^{\ov e}F^{\un c\ov a\ov b}+\tfrac{3}{8}G^{\un a\ov a\un c\ov b\un b}-\tfrac{3}{2}G^{\un b\ov a\un c\ov b\un a}+\tfrac{3}{8}G^{\un c\ov a\un b\ov b\un a}\}+D_{\un d}F^{\un c\ov b\ov c}\{2G^{\un a\ov d\ov a\un b\un d}-\tfrac{1}{2}G^{\un d\ov d\ov a\un a\un b}+11G^{\un d\ov a\un a\ov d\un b}\}+D_{\ov e}F^{\un a\ov a\ov b}\{G^{\un b\ov d\ov c\ov e\un c}+\tfrac{1}{8}G^{\un c\ov d\ov c\ov e\un b}+4G^{\un c\ov e\ov c\ov d\un b}\}+D^{\un a}D^{\ov d}F_{\un d}{}^{\ov a\ov b}\{G^{\ov c\un c\un b\un d}-2G^{\ov c\un d\un b\un c}+2\tilde G^{\ov c\un b\un c\un d}\}+D^{\ov a}F^{\un c\ov c}{}_{\ov e}\{6G^{\ov b\ov e\un b\ov d\un a}-8\tilde G^{\ov d\ov e\un b\ov b\un a}\}+D^{\ov b}F_{\ov e}{}^{\un b\un c}\{2G^{\ov a\ov d\ov c\ov e\un a}+2G^{\ov e\ov d\ov c\ov a\un a}\}+D^{\ov d}F^{\un c\ov b}{}_{\ov e}\{2G^{\un a\ov c\un b\ov e\ov a}-2G^{\un b\ov c\un a\ov e\ov a}\}+D^{\un a}F_{\un d}{}^{\ov a\ov b}\{\tfrac{17}{8}G^{\un b\ov d\un c\ov c\un d}-\tfrac{11}{4}G^{\un c\ov d\un b\ov c\un d}\}+D^{\un b}F^{\un c\ov b\ov c}\{-\tfrac{1}{2}G^{\ov a\ov d\un a}-\tfrac{7}{2}G^{\ov d\ov a\un a}\}+D^{\un c}F^{\ov c\un b}{}_{\un d}\{-G^{\un a\ov d\un d\ov b\ov a}+G^{\un d\ov d\un a\ov b\ov a}\}+D^{\un c}F_{\un d}{}^{\ov a\ov d}\{5G^{\un a\ov c\un d\ov b\un b}-\tfrac{13}{2}G^{\un d\ov c\un a\ov b\un b}\}+D_{\un d}F^{\un a\ov a\ov b}\{-\tfrac{11}{4}G^{\un b\ov d\un c\ov c\un d}+\tfrac{7}{2}G^{\un c\ov d\un b\ov c\un d}\}+D_{\ov e}F^{\un c\ov b\ov c}\{-20G^{\ov e\ov a\un a\ov d\un b}+\tfrac{27}{2}G^{\ov e\ov a\un b\ov d\un a}\}+D^{\un b}D^{\ov a}F_{\un d}{}^{\ov c\ov d}\{\tfrac{11}{2}G^{\ov b\un a\un c\un d}+\tfrac{3}{2}\tilde G^{\ov b\un c\un a\un d}\}+D^{\un c}D^{\ov d}F_{\un d}{}^{\ov a\ov b}\{6G^{\ov c\un a\un b\un d}-G^{\ov c\un d\un a\un b}\}+D_{\un d}D^{\ov a}F^{\un b\ov c\ov d}\{-6G^{\ov b\un a\un c\un d}-\tfrac{1}{2}\tilde G^{\ov b\un c\un a\un d}\}+D_{\un d}D^{\ov b}F^{\un a\ov c\ov d}\{-\tfrac{11}{2}G^{\ov a\un b\un c\un d}-\tfrac{3}{2}\tilde G^{\ov a\un c\un b\un d}\}+D_{\un d}D^{\ov b}F^{\un d\ov c\ov d}\{-G^{\ov a\un a\un b\un c}+\tilde G^{\ov a\un c\un a\un b}\}+D_{\un d}D^{\ov d}F^{\un a\ov a\ov b}\{-G^{\ov c\un c\un b\un d}+3G^{\ov c\un d\un b\un c}\}+G^{\ov b\ov c}{}_{\ov e}{}^{\un a}\{-\tfrac{33}{4}D^{\ov e}D^{\un b}F^{\un c\ov a\ov d}+\tfrac{39}{4}D^{\ov e}D^{\un c}F^{\un b\ov a\ov d}\}+G^{\ov b\ov c}{}_{\ov e}{}^{\un b}\{\tfrac{3}{2}D^{\ov e}D^{\un a}F^{\un c\ov a\ov d}-6D^{\ov e}D^{\un c}F^{\un a\ov a\ov d}\}+G^{\ov c}{}_{\ov e}{}^{\ov a\un b}\{-6D^{\un a}D^{\ov b}F^{\un c\ov d\ov e}+11D^{\un c}D^{\ov b}F^{\un a\ov d\ov e}\}+G^{\ov d}{}_{\ov e}{}^{\ov b\un b}\{-2D^{\ov a}D^{\un a}F^{\un c\ov c\ov e}+4D^{\ov a}D^{\un c}F^{\un a\ov c\ov e}\}+G^{\ov d}{}_{\ov e}{}^{\ov b\un c}\{-2D^{\un a}D^{\ov a}F^{\un b\ov c\ov e}+2D^{\un b}D^{\ov a}F^{\un a\ov c\ov e}\}+G^{\ov a}{}_{\un d}{}^{\ov d\un a}\{-6D^{\un d}D^{\un b}F^{\un c\ov b\ov c}+8D^{\un d}D^{\un c}F^{\un b\ov b\ov c}\}+G^{\ov b}{}_{\un d}{}^{\ov c\un a}\{-6D^{\un b}D^{\un c}F^{\un d\ov a\ov d}+4D^{\un b}D^{\un d}F^{\un c\ov a\ov d}\}+G^{\un c\ov c\un a\ov d}{}_{\un d}\{-3D^{\un b}F^{\un d\ov a\ov b}+4D^{\un d}F^{\un b\ov a\ov b}\}-2D^{\ov a}F^{\un a\un c}{}_{\un d}G^{\ov b\ov d\un b\ov c\un d}+2D^{\ov a}F_{\ov e}{}^{\un a\un c}G^{\ov e\ov d\ov c\ov b\un b}-4D^{\un c}F^{\un a\ov b\ov c}G^{\ov a\ov d\un b}+\tfrac{3}{8}D^{\un c}F^{\un a\ov c\ov d}G^{\ov a\ov b\un b}+\tfrac{7}{2}D^{\un c}F^{\un b\ov b\ov c}G^{\ov a\ov d\un a}-\tfrac{3}{4}D^{\un c}F^{\un b\ov c\ov d}G^{\ov a\ov b\un a}-\tfrac{1}{2}D_{\un d}F^{\ov a\un c\un d}\tilde G^{\ov d\ov c\un a\ov b\un b}-D_{\un d}F^{\ov b\un c\un d}\tilde G^{\ov d\ov c\un b\ov a\un a}-\tfrac{7}{2}D_{\un d}F^{\un c\ov a\ov d}G^{\un a\ov c\un d\ov b\un b}-\tfrac{7}{2}D_{\ov e}F^{\ov a\un b\un c}G^{\ov e\ov d\ov c\ov b\un a}-\tfrac{7}{2}D_{\ov e}F^{\ov b\un a\un c}G^{\ov e\ov d\ov c\ov a\un b}+\tfrac{11}{4}D_{\ov e}F^{\ov b\un b\un c}G^{\ov a\ov d\ov c\ov e\un a}-\tfrac{11}{4}D_{\ov e}F^{\ov c\un b\un c}G^{\ov d\ov b\ov a\ov e\un a}-2D_{\ov e}F^{\un b\ov a\ov b}G^{\ov e\ov d\un c\ov c\un a}-\tfrac{3}{8}D_{\ov e}F^{\un c\ov a\ov b}G^{\un a\ov d\ov c\ov e\un b}+3D^{\un a}D^{\ov b}F_{\un d}{}^{\ov c\ov d}G^{\ov a\un b\un c\un d}-\tfrac{9}{4}D^{\un a}D_{\un d}F^{\un c\ov a\ov b}G^{\ov c\un b\ov d\un d}+3D^{\un b}D_{\un d}F^{\un c\ov a\ov b}G^{\ov c\un a\ov d\un d}-12D^{\un c}D^{\ov a}F^{\un b\ov c}{}_{\ov e}G^{\ov d\ov e\ov b\un a}-\tfrac{1}{2}D_{\un d}D^{\ov a}F^{\un d\ov c\ov d}G^{\ov b\un b\un a\un c}-\tfrac{11}{2}D_{\un d}D^{\ov d}F^{\un c\ov a\ov b}G^{\ov c\un a\un b\un d}+D_{\un d}D^{\ov d}F^{\un d\ov a\ov b}G^{\ov c\un c\un a\un b}\big)+F_{\ov c\un c\un d}\big(D^{\un c}F^{\un b\ov a}{}_{\ov d}\{2\tilde G^{\ov b\ov d\un a\ov c\un d}-G^{\un a\ov c\un d\ov b\ov d}+G^{\un d\ov c\un a\ov b\ov d}\}+D^{\ov c}F^{\un a\ov a\ov b}\{G^{\un d\un b\un c}-\tfrac{1}{4}G^{\un d\un c\un b}\}+D^{\ov c}F^{\un c\ov a}{}_{\ov d}\{-\tfrac{3}{4}G^{\un d\ov d\un a\ov b\un b}+\tfrac{3}{2}G^{\un d\ov d\un b\ov b\un a}\}+D^{\ov c}F^{\un c\ov b}{}_{\ov d}\{\tfrac{3}{2}G^{\un d\ov a\un a\ov d\un b}-\tfrac{17}{4}G^{\un d\ov a\un b\ov d\un a}\}+D^{\ov c}F^{\un d\ov a}{}_{\ov d}\{-2G^{\un a\ov d\un b\ov b\un c}+2G^{\un b\ov d\un a\ov b\un c}\}+D^{\ov c}F^{\un d\ov b}{}_{\ov d}\{-2G^{\un a\ov a\un b\ov d\un c}+2G^{\un b\ov a\un a\ov d\un c}\}+D^{\ov c}F_{\ov d}{}^{\un a\un b}\{-G^{\un d\ov b\ov a\ov d\un c}-G^{\un d\ov d\un c\ov b\ov a}\}+D^{\ov c}F_{\ov d}{}^{\un b\un d}\{-G^{\un a\ov b\ov a\ov d\un c}-G^{\un a\ov d\un c\ov b\ov a}\}+D^{\un d}F^{\ov c\un b}{}_{\un e}\{2G^{\un a\ov b\un e\ov a\un c}-2G^{\un e\ov b\un a\ov a\un c}\}+D_{\ov d}F^{\ov c\un b\un d}\{5G^{\ov d\ov b\un a\ov a\un c}-2\tilde G^{\ov b\ov a\un c\ov d\un a}\}+D^{\un a}D_{\un e}F^{\un c\ov a\ov b}\{\tfrac{1}{2}G^{\ov c\un d\un b\un e}-G^{\ov c\un e\un b\un d}\}+G^{\ov b\ov a\un c}\{2D^{\un a}F^{\ov c\un b\un d}+2D^{\un d}F^{\ov c\un a\un b}\}+G^{\ov a\un c}{}_{\ov d}{}^{\un a}\{-6D^{\un b}D^{\ov c}F^{\un d\ov b\ov d}+6D^{\un d}D^{\ov c}F^{\un b\ov b\ov d}\}+G^{\ov a\un c}{}_{\ov d}{}^{\un b}\{6D^{\un a}D^{\ov c}F^{\un d\ov b\ov d}-12D^{\un d}D^{\ov c}F^{\un a\ov b\ov d}\}+G^{\un d\ov b\un c\ov a}{}_{\un e}\{2D^{\ov c}F^{\un a\un b\un e}+2D^{\un e}F^{\ov c\un a\un b}\}+F^{\ov c\un a\un b}D^{\un c}F_{\un e}{}^{\ov b}{}_{\ov d}D^{\un d}F^{\un e\ov a\ov d}-\tfrac{3}{8}F^{\un a\ov a\ov b}D^{\ov c}F^{\un b}{}_{\ov d\ov e}D^{\un d}F^{\un c\ov d\ov e}+\tfrac{3}{2}F^{\un b\ov b}{}_{\ov d}F_{\ov e}{}^{\un a\un d}D^{\ov c}D^{\ov e}F^{\un c\ov a\ov d}+4D^{\ov c}F^{\un a\ov a}{}_{\ov d}G^{\un d\ov b\un c\ov d\un b}+2D^{\ov c}F^{\un a\ov b}{}_{\ov d}G^{\un d\ov d\un c\ov a\un b}-D^{\ov c}F^{\un b\ov a\ov b}G^{\un d\un a\un c}-2D^{\ov c}F^{\un b\ov a}{}_{\ov d}G^{\un d\ov d\un c\ov b\un a}+2D^{\ov c}F^{\un b\ov b}{}_{\ov d}G^{\un d\ov a\un c\ov d\un a}-\tfrac{3}{4}D^{\un d}F^{\un a\ov a\ov b}G^{\ov c\un b\un c}-\tfrac{9}{4}D^{\un d}F^{\un a\ov b}{}_{\ov d}G^{\ov c\ov d\un c\ov a\un b}+\tfrac{23}{4}D^{\un d}F^{\un b\ov b}{}_{\ov d}G^{\ov c\ov d\un c\ov a\un a}-D_{\un e}F^{\ov c\un a\un e}G^{\un d\ov a\un c\ov b\un b}+4D_{\un e}F^{\ov c\un b\un e}G^{\un d\ov a\un c\ov b\un a}+\tfrac{7}{2}D^{\ov c}D_{\ov d}F^{\un c\ov a\ov b}G^{\ov d\un a\un b\un d}-\tfrac{3}{4}D^{\un d}D^{\ov c}F^{\un a\ov a\ov b}G^{\un b\un c}-18D^{\un d}D^{\ov c}F^{\un a\ov a}{}_{\ov d}G^{\ov b\un b\ov d\un c}+D^{\un d}D^{\ov c}F^{\un b\ov a\ov b}G^{\un a\un c}+18D^{\un d}D^{\ov c}F^{\un b\ov a}{}_{\ov d}G^{\ov b\un a\ov d\un c}-D^{\un d}D_{\un e}F^{\un c\ov a\ov b}G^{\ov c\un e\un a\un b}-\tfrac{1}{2}D_{\un e}D^{\un a}F^{\un c\ov a\ov b}G^{\ov c\un d\un b\un e}+\tfrac{1}{2}D_{\un e}D^{\un e}F^{\un c\ov a\ov b}G^{\ov c\un d\un a\un b}\big)+F^{\un a}{}_{\un c\un d}\big(D_{\un e}F_{\ov c}{}^{\un b\un d}\{G^{\ov c\ov a\un e\ov b\un c}+G^{\ov c\ov b\un c\ov a\un e}+\tfrac{1}{2}\tilde G^{\ov b\ov a\un c\ov c\un e}-\tfrac{1}{2}\tilde G^{\ov b\ov a\un e\ov c\un c}\}+G^{\ov b\un c}{}_{\ov c\un e}\{-\tfrac{1}{2}D^{\un d}D^{\un b}F^{\un e\ov a\ov c}+\tfrac{3}{2}D^{\un d}D^{\un e}F^{\un b\ov a\ov c}-D^{\un e}D^{\un b}F^{\un d\ov a\ov c}+\tfrac{1}{2}D^{\un e}D^{\un d}F^{\un b\ov a\ov c}\}+D^{\ov b}F^{\un c}{}_{\ov c\ov d}\{\tfrac{1}{2}G^{\un d\ov d\ov c\ov a\un b}-\tfrac{3}{2}G^{\un b\ov a\un d\ov d\ov c}+\tfrac{1}{2}G^{\un d\ov a\un b\ov d\ov c}\}+D_{\ov c}F^{\un b\ov b}{}_{\ov d}\{-\tfrac{43}{2}G^{\ov c\ov a\un c\ov d\un d}-12\tilde G^{\ov d\ov a\un d\ov c\un c}-G^{\un c\ov c\un d\ov d\ov a}\}+G^{\ov a}{}_{\un e\ov c}{}^{\un c}\{\tfrac{1}{2}D^{\un d}D^{\un e}F^{\un b\ov b\ov c}-D^{\un e}D^{\un b}F^{\un d\ov b\ov c}+\tfrac{1}{2}D^{\un e}D^{\un d}F^{\un b\ov b\ov c}\}+D^{\ov a}F^{\un c}{}_{\ov c\ov d}\{-\tfrac{1}{4}D^{\ov b}F^{\un d\ov c\ov d}F^{\un b}+4\tilde G^{\ov d\ov c\un d\ov b\un b}\}+D^{\ov b}F^{\un b}{}_{\ov c\ov d}\{12G^{\ov a\ov d\un c\ov c\un d}-\tfrac{1}{4}G^{\un c\ov a\un d\ov d\ov c}\}+D_{\ov c}F^{\un c\ov a\ov b}\{\tfrac{1}{4}G^{\ov c\un b\un d}+G^{\ov c\un d\un b}\}+D_{\ov c}F^{\un c\ov b}{}_{\ov d}\{\tfrac{1}{2}D^{\ov c}F^{\un d\ov a\ov d}F^{\un b}+G^{\un d\ov c\un b\ov d\ov a}\}+G^{\ov a\un c}{}_{\ov c\un e}\{-\tfrac{3}{2}D^{\un b}D^{\un d}F^{\un e\ov b\ov c}+3D^{\un b}D^{\un e}F^{\un d\ov b\ov c}\}+G^{\ov b\un b}{}_{\ov c\un e}\{\tfrac{1}{2}D^{\un c}D^{\un d}F^{\un e\ov a\ov c}-D^{\un c}D^{\un e}F^{\un d\ov a\ov c}\}+G_{\ov c}{}^{\un c\un b}{}_{\un e}\{-\tfrac{1}{2}D^{\un d}D^{\ov c}F^{\un e\ov a\ov b}+\tfrac{3}{2}D^{\un e}D^{\ov c}F^{\un d\ov a\ov b}\}+G_{\ov c\un e}{}^{\un b\un d}\{\tfrac{1}{4}D^{\un c}D^{\ov c}F^{\un e\ov a\ov b}-\tfrac{1}{2}D^{\un e}D^{\ov c}F^{\un c\ov a\ov b}\}+G^{\un b}{}_{\un e}\{\tfrac{1}{16}D^{\un c}D^{\un d}F^{\un e\ov a\ov b}-\tfrac{1}{8}D^{\un c}D^{\un e}F^{\un d\ov a\ov b}\}-2D^{\un c}F^{\un b\ov b}{}_{\ov c}G^{\ov a\ov c\un d}-\tfrac{1}{8}D^{\un c}F_{\un e}{}^{\ov a\ov b}G^{\un d\un e\un b}-D^{\un c}F_{\un e}{}^{\ov b}{}_{\ov c}G^{\un d\ov a\un b\ov c\un e}-D^{\un d}F_{\un e}{}^{\ov b}{}_{\ov c}G^{\un b\ov a\un e\ov c\un c}+2D_{\un e}F^{\un b\ov b}{}_{\ov c}G^{\un d\ov a\un e\ov c\un c}-D_{\un e}F^{\un e\ov b}{}_{\ov c}G^{\un c\ov c\un d\ov a\un b}-\tfrac{41}{2}D_{\ov c}F^{\un b\ov a}{}_{\ov d}G^{\ov c\ov d\un c\ov b\un d}+D_{\ov c}F^{\un b\un d}{}_{\un e}G^{\ov c\ov b\un c\ov a\un e}-3D_{\ov c}F^{\un c\ov a}{}_{\ov d}G^{\un b\ov c\un d\ov b\ov d}-14D_{\ov c}F^{\un d\ov a}{}_{\ov d}G^{\ov c\ov d\un c\ov b\un b}+\tfrac{1}{4}D^{\un c}D^{\ov a}F^{\un d}{}_{\ov c\ov d}G^{\ov c\ov d\ov b\un b}+D_{\un e}D_{\ov c}F^{\un e\ov a\ov b}G^{\ov c\un d\un b\un c}\big)+F_{\ov c}{}^{\un a}{}_{\un c}\big(D^{\ov c}F_{\un d}{}^{\ov a\ov b}\{-G^{\un b\un d\un c}-\tfrac{3}{16}G^{\un c\un d\un b}+G^{\un d\un b\un c}\}+G^{\ov b\un b}{}_{\ov d\un d}\{\tfrac{3}{2}D^{\ov c}D^{\un c}F^{\un d\ov a\ov d}-3D^{\ov c}D^{\un d}F^{\un c\ov a\ov d}-2D^{\un d}D^{\ov c}F^{\un c\ov a\ov d}\}+D^{\ov b}F^{\un b}{}_{\ov d\ov e}\{-G^{\ov a\ov e\ov d\ov c\un c}-\tfrac{3}{4}G^{\ov c\ov e\ov d\ov a\un c}\}+D^{\ov c}F_{\ov d}{}^{\un b}{}_{\un d}\{-G^{\un d\ov b\ov a\ov d\un c}-G^{\un d\ov d\un c\ov b\ov a}\}+D_{\un d}F^{\ov c\un b}{}_{\un e}\{-2G^{\un d\ov b\un e\ov a\un c}+2G^{\un e\ov b\un d\ov a\un c}\}+D_{\un d}F^{\un b\ov b}{}_{\ov d}\{-G^{\un c\ov d\ov a\ov c\un d}+G^{\un d\ov d\ov a\ov c\un c}\}+D_{\ov d}F^{\ov c\un b}{}_{\un d}\{6G^{\ov d\ov b\un d\ov a\un c}-2\tilde G^{\ov b\ov a\un c\ov d\un d}\}+D_{\ov d}F^{\un b\ov b}{}_{\ov e}\{-\tfrac{9}{2}G^{\ov c\ov e\ov a\ov d\un c}-5G^{\ov d\ov e\ov a\ov c\un c}\}+G_{\ov d}{}^{\ov b\un b\ov a}{}_{\un d}\{3D^{\ov c}F^{\ov d\un c\un d}+D^{\ov d}F^{\ov c\un c\un d}\}+G^{\un b}{}_{\un d}\{\tfrac{3}{16}D^{\ov c}D^{\un c}F^{\un d\ov a\ov b}-\tfrac{3}{8}D^{\ov c}D^{\un d}F^{\un c\ov a\ov b}\}+\tfrac{3}{4}D^{\ov c}F^{\ov a\un c}{}_{\un d}G^{\ov b\un b\un d}+D^{\ov c}F^{\un b\ov a}{}_{\ov d}G^{\ov b\ov d\un c}-D^{\ov c}F^{\un b\ov b}{}_{\ov d}G^{\ov d\ov a\un c}+\tfrac{3}{4}D^{\ov c}F^{\un c}{}_{\ov d\ov e}G^{\ov d\ov b\ov a\ov e\un b}+\tfrac{7}{2}D^{\ov c}F_{\un d}{}^{\ov b}{}_{\ov d}G^{\un c\ov d\un d\ov a\un b}+\tfrac{3}{16}D^{\un c}F_{\un d}{}^{\ov a\ov b}G^{\ov c\un d\un b}+\tfrac{7}{2}D^{\un c}F_{\un d}{}^{\ov b}{}_{\ov d}G^{\ov c\ov a\un b\ov d\un d}+2D_{\un d}F^{\ov c\un b\un d}G^{\ov b\ov a\un c}-D_{\un d}F^{\ov c}{}_{\un e}{}^{\un d}G^{\un c\ov b\un b\ov a\un e}+\tfrac{1}{2}D_{\un d}F^{\un d\ov a\ov c}G^{\ov b\un b\un c}+D_{\un d}F^{\un d\ov c}{}_{\ov d}G^{\ov d\ov b\un b\ov a\un c}+\tfrac{3}{4}D^{\ov c}D^{\ov a}F^{\un c}{}_{\ov d\ov e}G^{\ov d\ov e\ov b\un b}-\tfrac{11}{4}D^{\ov c}D^{\ov b}F^{\un b}{}_{\ov d\ov e}G^{\ov d\ov e\ov a\un c}-7D^{\ov c}D_{\ov d}F^{\un b\ov b}{}_{\ov e}G^{\ov a\ov e\ov d\un c}-11D^{\un b}D^{\ov c}F_{\un d}{}^{\ov b}{}_{\ov d}G^{\ov a\un c\ov d\un d}-2D^{\un c}D^{\ov c}F_{\un d}{}^{\ov b}{}_{\ov d}G^{\ov a\un b\ov d\un d}-D_{\un d}D_{\un e}F^{\un c\ov a\ov b}G^{\ov c\un e\un b\un d}\big)+D_{\ov c}F_{\un c}{}^{\ov a}{}_{\ov d}\big(F^{\un b}\{\tfrac{3}{2}G^{\ov c\ov b\un a\ov d\un c}-G^{\ov c\ov b\un c\ov d\un a}+G^{\ov c\ov d\un c\ov b\un a}+\tilde G^{\ov b\ov d\un a\ov c\un c}-\tilde G^{\ov b\ov d\un c\ov c\un a}\}+F^{\un a\ov b}{}_{\ov e}\{24\tilde G^{\ov e\ov d\un c\ov c\un b}+12G^{\un b\ov e\ov d\ov c\un c}+9G^{\un b\ov c\un c\ov e\ov d}\}+F^{\un a\un b}{}_{\un d}\{-\tfrac{1}{2}F^{\un c\un d}{}_{\un e}D^{\ov c}F^{\un e\ov b\ov d}-\tfrac{3}{2}G^{\ov c\ov b\un d\ov d\un c}+\tilde G^{\ov b\ov d\un c\ov c\un d}\}+D^{\un a}F_{\un d}{}^{\ov b\ov d}\{-2G^{\ov c\un c\un b\un d}+4G^{\ov c\un d\un b\un c}-6\tilde G^{\ov c\un b\un c\un d}\}+D^{\un c}F_{\un d}{}^{\ov b\ov d}\{-12G^{\ov c\un a\un b\un d}+2G^{\ov c\un d\un a\un b}-2\tilde G^{\ov c\un b\un a\un d}\}+F^{\un b\ov b}{}_{\ov e}\{-\tfrac{9}{2}G^{\un a\ov e\ov d\ov c\un c}-3G^{\un a\ov c\un c\ov e\ov d}\}+D^{\ov c}F^{\un c\ov d}{}_{\ov e}\{14G^{\ov b\un a\ov e\un b}-4G^{\ov b\un b\ov e\un a}\}+D_{\un d}F^{\un a\ov b\ov d}\{2G^{\ov c\un c\un b\un d}+4\tilde G^{\ov c\un b\un c\un d}\}+D_{\un d}F^{\un c\ov b\ov d}\{13G^{\ov c\un a\un b\un d}+\tilde G^{\ov c\un b\un a\un d}\}+D_{\ov e}F^{\un b\ov b\ov d}\{-12G^{\ov c\un a\ov e\un c}+6G^{\ov c\un c\ov e\un a}\}+G^{\ov d}{}_{\ov e}{}^{\ov c\un a}\{-\tfrac{23}{2}D^{\un b}F^{\un c\ov b\ov e}+\tfrac{33}{4}D^{\un c}F^{\un b\ov b\ov e}\}+4F^{\ov c\un a\un b}F^{\un c}{}_{\un d\un e}D^{\un d}F^{\un e\ov b\ov d}-\tfrac{25}{8}D^{\ov c}F^{\un a\ov b\ov d}G^{\un b\un c}+15D^{\ov c}F^{\un a\ov d}{}_{\ov e}G^{\ov b\un b\ov e\un c}+\tfrac{23}{8}D^{\ov c}F^{\un b\ov b\ov d}G^{\un a\un c}-28D^{\ov c}F^{\un b\ov d}{}_{\ov e}G^{\ov b\un a\ov e\un c}-3D^{\un c}F^{\un a\ov b}{}_{\ov e}G^{\ov d\ov e\ov c\un b}-\tfrac{1}{2}D_{\un d}F^{\un b\ov b\ov d}\tilde G^{\ov c\un a\un c\un d}-2D_{\un d}F^{\un d\ov b\ov d}G^{\ov c\un c\un a\un b}-\tfrac{11}{2}D_{\ov e}F^{\ov c\un b\un c}G^{\ov b\ov d\ov e\un a}+24D_{\ov e}F^{\un a\ov b\ov d}G^{\ov c\un b\ov e\un c}\big)+D_{\ov c}F_{\un c}{}^{\ov a\ov b}\big(F^{\un a}{}_{\ov d\ov e}\{-\tilde G^{\ov e\ov d\un b\ov c\un c}+2\tilde G^{\ov e\ov d\un c\ov c\un b}+G^{\un b\ov e\ov d\ov c\un c}+4G^{\un c\ov e\ov c\ov d\un b}+\tfrac{5}{8}G^{\un c\ov e\ov d\ov c\un b}+G^{\un b\ov c\un c\ov e\ov d}-G^{\un c\ov c\un b\ov e\ov d}\}+F^{\un b}{}_{\ov d\ov e}\{\tfrac{21}{8}G^{\ov c\ov e\un a\ov d\un c}-2G^{\ov c\ov e\un c\ov d\un a}-\tfrac{1}{4}G^{\un a\ov e\ov d\ov c\un c}-\tfrac{1}{8}G^{\un c\ov e\ov d\ov c\un a}-\tfrac{1}{4}G^{\un a\ov c\un c\ov e\ov d}+\tfrac{1}{4}G^{\un c\ov c\un a\ov e\ov d}\}+D^{\ov c}F_{\ov d}{}^{\un b}{}_{\un d}\{3G^{\ov d\un a\un c\un d}+\tfrac{5}{2}G^{\ov d\un d\un a\un c}+\tfrac{1}{2}\tilde G^{\ov d\un c\un a\un d}\}+D_{\ov d}F^{\ov c\un b}{}_{\un d}\{2G^{\ov d\un a\un c\un d}+2G^{\ov d\un d\un a\un c}+\tfrac{1}{2}\tilde G^{\ov d\un c\un a\un d}\}+F_{\ov d}{}^{\un a\un b}\{-2G^{\ov c\ov d\un c}+G^{\ov d\ov c\un c}\}+D^{\un c}F_{\ov d}{}^{\un b}{}_{\un d}\{-2G^{\ov c\un a\ov d\un d}+4G^{\ov c\un d\ov d\un a}\}+D_{\un d}F_{\ov d}{}^{\un b\un c}\{-2G^{\ov c\un a\ov d\un d}-2G^{\ov c\un d\ov d\un a}\}+G^{\ov c}{}_{\un d}{}^{\un b}{}_{\un e}\{D^{\un a}F^{\un c\un d\un e}-D^{\un e}F^{\un a\un c\un d}\}-\tfrac{19}{4}D^{\ov c}F^{\un b}{}_{\ov d\ov e}G^{\ov d\un a\ov e\un c}-D_{\un d}F^{\un c\un d}{}_{\un e}G^{\ov c\un e\un a\un b}+D_{\un d}F^{\un d\ov c}{}_{\ov d}\tilde G^{\ov d\un b\un a\un c}+\tfrac{11}{4}D_{\ov d}F_{\ov e}{}^{\un b\un c}G^{\ov c\ov e\ov d\un a}\big)+F^{\un b}\big(D^{\ov a}F_{\un c\ov c\ov d}\{-G^{\ov b\ov c\un c\ov d\un a}+\tfrac{1}{4}G^{\un a\ov d\ov c\ov b\un c}-G^{\un c\ov d\ov c\ov b\un a}+\tfrac{1}{4}G^{\un a\ov b\un c\ov d\ov c}-G^{\un c\ov b\un a\ov d\ov c}\}+D_{\un c}F_{\un d}{}^{\ov b}{}_{\ov c}\{\tfrac{1}{4}G^{\un a\ov a\un c\ov c\un d}-\tfrac{1}{2}G^{\un a\ov a\un d\ov c\un c}-\tfrac{3}{2}G^{\un c\ov a\un a\ov c\un d}+4G^{\un d\ov a\un a\ov c\un c}\}+D_{\ov c}F_{\un c}{}^{\ov b}{}_{\ov d}\{-\tfrac{1}{2}G^{\un a\ov d\ov a\ov c\un c}+2G^{\un c\ov d\ov a\ov c\un a}-\tfrac{1}{2}G^{\un a\ov c\un c\ov d\ov a}+2G^{\un c\ov c\un a\ov d\ov a}\}+D^{\ov b}F_{\un c\ov c\ov d}\{G^{\ov a\ov d\un a\ov c\un c}-\tfrac{1}{2}\tilde G^{\ov d\ov c\un c\ov a\un a}\}+D_{\un c}F_{\un d}{}^{\ov a\ov b}\{\tfrac{1}{8}G^{\un c\un a\un d}-\tfrac{1}{4}G^{\un d\un a\un c}\}+G_{\ov c\ov d}{}^{\ov a}{}_{\un c}\{-\tfrac{1}{4}D^{\un a}D^{\ov b}F^{\un c\ov c\ov d}+D^{\un c}D^{\ov b}F^{\un a\ov c\ov d}\}+G^{\ov b\un a}{}_{\ov c\un c}\{-6D_{\un d}D^{\un c}F^{\un d\ov a\ov c}+3D_{\un d}D^{\un d}F^{\un c\ov a\ov c}\}+G^{\un a}{}_{\un c}\{-\tfrac{3}{4}D_{\un d}D^{\un c}F^{\un d\ov a\ov b}+\tfrac{3}{8}D_{\un d}D^{\un d}F^{\un c\ov a\ov b}\}-\tfrac{3}{2}F^{\ov a}{}_{\un c\un d}D^{\ov b}F^{\un a}{}_{\ov c\ov d}D^{\un d}F^{\un c\ov c\ov d}-\tfrac{3}{2}D_{\un c}F^{\ov a}{}_{\un d}{}^{\un c}G^{\ov b\un a\un d}-6D_{\un c}F_{\ov c\un d}{}^{\un c}G^{\ov c\ov b\un a\ov a\un d}+\tfrac{3}{2}D_{\un c}D^{\ov a}F^{\un c}{}_{\ov c\ov d}G^{\ov c\ov d\ov b\un a}+D_{\un c}D_{\un d}F^{\un a\ov b}{}_{\ov c}G^{\ov a\un d\ov c\un c}+3D_{\un c}D_{\ov c}F^{\un a\ov b}{}_{\ov d}G^{\ov a\ov d\ov c\un c}-3D_{\un c}D_{\ov c}F^{\un c\ov b}{}_{\ov d}G^{\ov a\ov d\ov c\un a}\big)+F^{\un a\un b}{}_{\un c}\big(D_{\ov c}F_{\un d}{}^{\ov b}{}_{\ov d}\{-G^{\ov c\ov a\un d\ov d\un c}-3G^{\ov c\ov d\un c\ov a\un d}-\tilde G^{\ov d\ov a\un c\ov c\un d}+\tfrac{1}{2}G^{\un c\ov d\ov a\ov c\un d}+\tfrac{1}{2}G^{\un c\ov c\un d\ov d\ov a}-G^{\un d\ov c\un c\ov d\ov a}\}+D^{\ov a}F_{\un d\ov c\ov d}\{\tfrac{1}{4}F^{\un c\un d}{}_{\un e}D^{\ov b}F^{\un e\ov c\ov d}-G^{\ov b\ov c\un c\ov d\un d}+G^{\ov b\ov c\un d\ov d\un c}-\tfrac{1}{4}G^{\un c\ov b\un d\ov d\ov c}+\tfrac{1}{2}G^{\un d\ov b\un c\ov d\ov c}\}+G^{\ov b}{}_{\un d\ov c\un e}\{-\tfrac{1}{4}D^{\un c}D^{\un d}F^{\un e\ov a\ov c}+\tfrac{1}{2}D^{\un c}D^{\un e}F^{\un d\ov a\ov c}+\tfrac{1}{2}D^{\un d}D^{\un c}F^{\un e\ov a\ov c}-D^{\un d}D^{\un e}F^{\un c\ov a\ov c}\}+D_{\un d}F_{\un e}{}^{\ov b}{}_{\ov c}\{-\tfrac{1}{4}G^{\un c\ov a\un d\ov c\un e}+\tfrac{1}{2}G^{\un c\ov a\un e\ov c\un d}\}+G^{\ov b}{}_{\ov c\ov d\un d}\{-\tfrac{1}{2}D^{\un c}D^{\ov d}F^{\un d\ov a\ov c}+D^{\un d}D^{\ov d}F^{\un c\ov a\ov c}\}+G_{\ov c\ov d}{}^{\ov a}{}_{\un d}\{\tfrac{1}{4}D^{\un c}D^{\ov b}F^{\un d\ov c\ov d}-\tfrac{1}{2}D^{\un d}D^{\ov b}F^{\un c\ov c\ov d}\}+G^{\ov b\un c}{}_{\ov c\un d}\{-4D_{\un e}D^{\un d}F^{\un e\ov a\ov c}+2D_{\un e}D^{\un e}F^{\un d\ov a\ov c}\}+G^{\un c}{}_{\un d}\{-\tfrac{1}{2}D_{\un e}D^{\un d}F^{\un e\ov a\ov b}+\tfrac{1}{4}D_{\un e}D^{\un e}F^{\un d\ov a\ov b}\}+F^{\ov b}{}_{\un d\un e}D^{\ov a}F^{\un c}{}_{\ov c\ov d}D^{\un e}F^{\un d\ov c\ov d}+D^{\un c}F_{\un d}{}^{\ov b}{}_{\ov c}G^{\ov a\ov c\un d}+\tfrac{1}{4}D^{\un c}F_{\un d\ov c\ov d}G^{\ov a\ov d\ov c\ov b\un d}+D_{\un d}F^{\ov b}{}_{\un e}{}^{\un d}G^{\ov a\un c\un e}\big)+F^{\un a\ov b}{}_{\ov c}\big(D_{\un c}F_{\ov d}{}^{\un b}{}_{\un d}\{8\tilde G^{\ov c\ov a\un c\ov d\un d}-12\tilde G^{\ov c\ov a\un d\ov d\un c}-4G^{\un c\ov c\ov a\ov d\un d}+4G^{\un d\ov c\ov a\ov d\un c}-4G^{\un c\ov d\un d\ov c\ov a}+4G^{\un d\ov d\un c\ov c\ov a}\}+D_{\un c}D_{\ov d}F_{\un d}{}^{\ov a\ov c}\{12G^{\ov d\un c\un b\un d}-9G^{\ov d\un d\un b\un c}+2\tilde G^{\ov d\un b\un c\un d}\}+G^{\ov a}{}_{\ov d\ov e\un c}\{3D^{\ov e}D^{\un b}F^{\un c\ov c\ov d}-\tfrac{3}{2}D^{\ov e}D^{\un c}F^{\un b\ov c\ov d}+9D^{\un b}D^{\ov e}F^{\un c\ov c\ov d}\}+D_{\un c}F^{\un b}{}_{\un d\un e}\{-2G^{\un c\ov a\un d\ov c\un e}+2G^{\un d\ov a\un c\ov c\un e}\}+D_{\ov d}F_{\ov e}{}^{\un b}{}_{\un c}\{8G^{\ov d\ov c\ov a\ov e\un c}+10G^{\ov e\ov c\ov a\ov d\un c}\}+G^{\ov c\un b}{}_{\ov d\un c}\{-4D_{\un d}D^{\un c}F^{\un d\ov a\ov d}+2D_{\un d}D^{\un d}F^{\un c\ov a\ov d}\}+G^{\un b}{}_{\un c}\{-\tfrac{1}{2}D_{\un d}D^{\un c}F^{\un d\ov a\ov c}+\tfrac{1}{4}D_{\un d}D^{\un d}F^{\un c\ov a\ov c}\}+4D^{\ov a}F_{\un c\ov d\ov e}G^{\un c\ov c\un b\ov e\ov d}+\tfrac{1}{2}D_{\un c}F^{\ov c}{}_{\un d}{}^{\un c}G^{\ov a\un b\un d}+2D_{\un c}F^{\un b\un c}{}_{\un d}G^{\ov a\ov c\un d}-2D_{\un c}F^{\un c}{}_{\ov d\ov e}G^{\ov e\ov c\ov a\ov d\un b}+2D_{\ov d}F^{\un b}{}_{\un c\un d}G^{\ov d\ov a\un c\ov c\un d}-\tfrac{15}{2}D^{\un b}D_{\un c}F_{\un d}{}^{\ov a}{}_{\ov d}G^{\ov c\un c\ov d\un d}-4D_{\un c}D^{\ov c}F^{\un b}{}_{\ov d\ov e}G^{\ov d\ov e\ov a\un c}-\tfrac{1}{2}D_{\un c}D^{\ov c}F^{\un c}{}_{\ov d\ov e}G^{\ov d\ov e\ov a\un b}\big)+F^{\un a}\big(D_{\un c}F_{\ov c}{}^{\un b}{}_{\un d}\{-\tfrac{1}{2}G^{\ov c\ov a\un d\ov b\un c}-\tfrac{1}{4}\tilde G^{\ov b\ov a\un c\ov c\un d}+\tfrac{1}{4}\tilde G^{\ov b\ov a\un d\ov c\un c}\}+D^{\ov a}F_{\un c\ov c\ov d}\{\tfrac{1}{4}G^{\un c\ov d\ov c\ov b\un b}+\tfrac{1}{4}G^{\un c\ov b\un b\ov d\ov c}\}+D_{\un c}F_{\un d}{}^{\ov a\ov b}\{-\tfrac{1}{16}G^{\un c\un b\un d}+\tfrac{1}{8}G^{\un d\un b\un c}\}+G^{\ov a}{}_{\un c\ov c\un d}\{\tfrac{1}{2}D^{\un d}D^{\un b}F^{\un c\ov b\ov c}-\tfrac{3}{4}D^{\un d}D^{\un c}F^{\un b\ov b\ov c}\}+G^{\ov b\un b}{}_{\ov c\un c}\{3D_{\un d}D^{\un c}F^{\un d\ov a\ov c}-\tfrac{3}{2}D_{\un d}D^{\un d}F^{\un c\ov a\ov c}\}+G^{\ov b}{}_{\un c\ov c\un d}\{\tfrac{3}{4}D^{\un c}D^{\un b}F^{\un d\ov a\ov c}-\tfrac{5}{4}D^{\un c}D^{\un d}F^{\un b\ov a\ov c}\}+G^{\un b}{}_{\un c}\{\tfrac{3}{8}D_{\un d}D^{\un c}F^{\un d\ov a\ov b}-\tfrac{3}{16}D_{\un d}D^{\un d}F^{\un c\ov a\ov b}\}+\tfrac{3}{4}F^{\ov a}{}_{\un c\un d}D^{\ov b}F^{\un b}{}_{\ov c\ov d}D^{\un d}F^{\un c\ov c\ov d}+\tfrac{3}{4}D_{\un c}F^{\ov a}{}_{\un d}{}^{\un c}G^{\ov b\un b\un d}-\tfrac{3}{4}D_{\un c}F^{\un c}{}_{\ov c\ov d}G^{\ov c\ov b\ov a\ov d\un b}+3D_{\un c}F_{\ov c\un d}{}^{\un c}G^{\ov c\ov b\un b\ov a\un d}-\tfrac{3}{4}D_{\un c}D^{\ov a}F^{\un c}{}_{\ov c\ov d}G^{\ov c\ov d\ov b\un b}-\tfrac{1}{4}D_{\un c}D^{\ov b}F^{\un b}{}_{\ov c\ov d}G^{\ov c\ov d\ov a\un c}-D_{\un c}D_{\ov c}F^{\un b\ov b}{}_{\ov d}G^{\ov a\ov d\ov c\un c}+\tfrac{1}{4}D_{\un c}D_{\ov c}F_{\un d}{}^{\ov a\ov b}G^{\ov c\un c\un b\un d}\big)+F^{\un b\ov b}{}_{\ov c}\big(D_{\un c}F_{\ov d}{}^{\un a}{}_{\un d}\{-2\tilde G^{\ov c\ov a\un c\ov d\un d}+2\tilde G^{\ov c\ov a\un d\ov d\un c}+G^{\un c\ov c\ov a\ov d\un d}-G^{\un d\ov c\ov a\ov d\un c}+G^{\un c\ov d\un d\ov c\ov a}-G^{\un d\ov d\un c\ov c\ov a}\}+D_{\un c}D_{\ov d}F_{\un d}{}^{\ov a\ov c}\{-2G^{\ov d\un c\un a\un d}+2G^{\ov d\un d\un a\un c}-\tfrac{1}{2}\tilde G^{\ov d\un a\un c\un d}\}+G^{\ov a}{}_{\ov d\ov e\un c}\{-\tfrac{3}{2}D^{\ov e}D^{\un a}F^{\un c\ov c\ov d}+\tfrac{3}{4}D^{\ov e}D^{\un c}F^{\un a\ov c\ov d}-3D^{\un a}D^{\ov e}F^{\un c\ov c\ov d}\}+D_{\un c}F^{\un a}{}_{\un d\un e}\{G^{\un c\ov a\un d\ov c\un e}-G^{\un d\ov a\un c\ov c\un e}\}+D_{\ov d}F_{\ov e}{}^{\un a}{}_{\un c}\{-G^{\ov d\ov c\ov a\ov e\un c}-\tfrac{3}{2}G^{\ov e\ov c\ov a\ov d\un c}\}+G^{\ov a\un a}{}_{\ov d\un c}\{2D_{\un d}D^{\un c}F^{\un d\ov c\ov d}-D_{\un d}D^{\un d}F^{\un c\ov c\ov d}\}-D_{\un c}F^{\un a\un c}{}_{\un d}G^{\ov a\ov c\un d}-D_{\ov d}F^{\un a}{}_{\un c\un d}G^{\ov d\ov a\un c\ov c\un d}-2D_{\un c}D_{\ov d}F^{\un c\ov a}{}_{\ov e}G^{\ov c\ov e\ov d\un a}\big)+F^{\un b}{}_{\ov c\ov d}\big(D_{\un c}F_{\un d}{}^{\ov a\ov b}\{-\tfrac{1}{8}G^{\un d\ov d\ov c\un a\un c}-\tfrac{5}{4}G^{\un c\ov d\un a\ov c\un d}+3G^{\un d\ov d\un a\ov c\un c}\}+G^{\ov a}{}_{\un c}{}^{\ov b}{}_{\un d}\{\tfrac{3}{4}D^{\un a}D^{\un c}F^{\un d\ov c\ov d}-\tfrac{1}{4}D^{\un c}D^{\un a}F^{\un d\ov c\ov d}+\tfrac{1}{2}D^{\un c}D^{\un d}F^{\un a\ov c\ov d}\}+G^{\ov a}{}_{\un c}{}^{\ov b\un a}\{\tfrac{1}{2}D_{\un d}D^{\un c}F^{\un d\ov c\ov d}-\tfrac{1}{4}D_{\un d}D^{\un d}F^{\un c\ov c\ov d}\}+G^{\ov c}{}_{\un c}{}^{\ov d\un a}\{\tfrac{1}{2}D_{\un d}D^{\un c}F^{\un d\ov a\ov b}-\tfrac{1}{4}D_{\un d}D^{\un d}F^{\un c\ov a\ov b}\}+G^{\ov c}{}_{\un c}{}^{\ov d}{}_{\un d}\{\tfrac{3}{4}D^{\un c}D^{\un a}F^{\un d\ov a\ov b}-\tfrac{3}{2}D^{\un c}D^{\un d}F^{\un a\ov a\ov b}\}-\tfrac{5}{4}D_{\un c}F^{\un c\ov c\ov d}G^{\ov a\ov b\un a}+4D^{\un a}D^{\ov a}F_{\un c}{}^{\ov c}{}_{\ov e}G^{\ov d\ov e\ov b\un c}-\tfrac{3}{4}D^{\un a}D_{\ov e}F_{\un c}{}^{\ov a\ov b}G^{\ov c\ov d\ov e\un c}+\tfrac{1}{4}D^{\un a}D_{\ov e}F_{\un c}{}^{\ov c\ov d}G^{\ov a\ov b\ov e\un c}-2D_{\un c}D^{\ov b}F^{\un c\ov d}{}_{\ov e}G^{\ov c\ov e\ov a\un a}+\tfrac{1}{4}D_{\un c}D_{\ov e}F^{\un c\ov a\ov b}G^{\ov c\ov d\ov e\un a}+4D_{\un c}D_{\ov e}F^{\un c\ov a\ov d}G^{\ov b\ov c\ov e\un a}+\tfrac{1}{4}D_{\un c}D_{\ov e}F^{\un c\ov c\ov d}G^{\ov a\ov b\ov e\un a}+\tfrac{3}{2}D_{\ov e}D_{\un c}F^{\un a\ov a\ov d}G^{\ov b\ov c\ov e\un c}\big)+F^{\un a}{}_{\ov c\ov d}\big(D_{\un c}F_{\un d}{}^{\ov a\ov b}\{\tfrac{1}{4}G^{\un d\ov d\ov c\un b\un c}+G^{\un c\ov d\un b\ov c\un d}-2G^{\un d\ov d\un b\ov c\un c}\}+G^{\ov a}{}_{\un c}{}^{\ov b}{}_{\un d}\{-3D^{\un b}D^{\un c}F^{\un d\ov c\ov d}+D^{\un c}D^{\un b}F^{\un d\ov c\ov d}-2D^{\un c}D^{\un d}F^{\un b\ov c\ov d}\}+D_{\un c}F^{\ov c\un b}{}_{\un d}\{-G^{\un c\ov d\un d\ov b\ov a}+G^{\un d\ov d\un c\ov b\ov a}\}+G^{\ov b\ov c}{}_{\ov e\un c}\{7D^{\ov e}D^{\un b}F^{\un c\ov a\ov d}-\tfrac{17}{4}D^{\ov e}D^{\un c}F^{\un b\ov a\ov d}\}+G^{\ov c}{}_{\ov e}{}^{\ov a}{}_{\un c}\{-6D^{\un b}D^{\ov b}F^{\un c\ov d\ov e}+4D^{\un c}D^{\ov b}F^{\un b\ov d\ov e}\}+G^{\ov c}{}_{\un c}{}^{\ov d}{}_{\un d}\{-D^{\un c}D^{\un b}F^{\un d\ov a\ov b}+2D^{\un c}D^{\un d}F^{\un b\ov a\ov b}\}-\tfrac{1}{2}D^{\un b}F_{\un c}{}^{\ov a\ov b}G^{\ov d\ov c\un c}+\tfrac{5}{8}D_{\un c}F^{\un c\ov c\ov d}G^{\ov a\ov b\un b}+\tfrac{7}{2}D_{\ov e}F^{\ov c\un b}{}_{\un c}G^{\ov d\ov b\ov a\ov e\un c}-2D^{\un b}D_{\un c}F_{\un d}{}^{\ov a\ov d}G^{\ov b\un c\ov c\un d}+D^{\un b}D_{\ov e}F_{\un c}{}^{\ov a\ov b}G^{\ov c\ov d\ov e\un c}-D^{\un b}D_{\ov e}F_{\un c}{}^{\ov c\ov d}G^{\ov a\ov b\ov e\un c}\big)+F_{\un c\un d\un e}\big(D^{\un d}F_{\ov c}{}^{\un b\un e}\{-G^{\ov c\ov a\un a\ov b\un c}+2G^{\ov c\ov a\un c\ov b\un a}+\tfrac{1}{2}\tilde G^{\ov b\ov a\un a\ov c\un c}-\tfrac{1}{2}\tilde G^{\ov b\ov a\un c\ov c\un a}\}+D^{\un d}F^{\un e\ov b}{}_{\ov c}\{-\tfrac{1}{2}G^{\un c\ov a\un a\ov c\un b}+\tfrac{3}{4}G^{\un c\ov a\un b\ov c\un a}\}+G^{\ov a\un a}{}_{\ov c}{}^{\un c}\{2D^{\un d}D^{\un b}F^{\un e\ov b\ov c}-\tfrac{5}{4}D^{\un d}D^{\un e}F^{\un b\ov b\ov c}\}+G^{\ov a\un b}{}_{\ov c}{}^{\un c}\{-\tfrac{1}{2}D^{\un d}D^{\un a}F^{\un e\ov b\ov c}+\tfrac{3}{4}D^{\un d}D^{\un e}F^{\un a\ov b\ov c}\}+G^{\ov b\un c}{}_{\ov c}{}^{\un a}\{D^{\un d}D^{\un b}F^{\un e\ov a\ov c}-\tfrac{3}{4}D^{\un d}D^{\un e}F^{\un b\ov a\ov c}\}+\tfrac{3}{4}D^{\un c}F^{\un a\ov b}{}_{\ov c}G^{\un d\ov c\un e\ov a\un b}-\tfrac{5}{4}D^{\un c}F^{\un b\ov b}{}_{\ov c}G^{\un d\ov c\un e\ov a\un a}-\tfrac{1}{2}D^{\un d}F_{\ov c}{}^{\un a\un e}G^{\ov c\ov a\un c\ov b\un b}-3D^{\un e}F^{\un b\ov b}{}_{\ov c}G^{\un d\ov a\un a\ov c\un c}+D^{\un c}D_{\ov c}F^{\un d\ov a\ov b}G^{\ov c\un e\un a\un b}+\tfrac{1}{2}D^{\un d}D^{\un e}F^{\un a\ov a}{}_{\ov c}G^{\ov b\un c\ov c\un b}+\tfrac{3}{2}D^{\un d}D_{\ov c}F^{\un a\ov a\ov b}G^{\ov c\un c\un b\un e}-\tfrac{1}{2}D^{\un d}D_{\ov c}F^{\un e\ov a\ov b}G^{\ov c\un a\un b\un c}\big)+D_{\un c}F_{\un d\ov c\ov d}\big(F^{\un a\ov a\ov b}\{\tfrac{1}{8}G^{\un b\ov c\un d\ov d\un c}+\tfrac{1}{8}G^{\un c\ov c\un b\ov d\un d}-\tfrac{1}{2}G^{\un d\ov c\un b\ov d\un c}\}+D^{\ov b}F^{\un a\ov c\ov d}\{\tfrac{1}{2}G^{\ov a\un b\un c\un d}+\tfrac{1}{2}\tilde G^{\ov a\un d\un b\un c}\}-2F^{\ov a\un a\un c}G^{\ov b\ov c\un b\ov d\un d}+\tfrac{1}{2}F^{\ov a\un c\un d}\tilde G^{\ov d\ov c\un a\ov b\un b}-2F^{\ov b\un b\un c}G^{\ov a\ov c\un a\ov d\un d}+F^{\ov b\un c\un d}\tilde G^{\ov d\ov c\un b\ov a\un a}-\tfrac{1}{2}D^{\ov a}F^{\un b\ov c\ov d}G^{\ov b\un a\un c\un d}+\tfrac{1}{2}D^{\ov a}F^{\un c\ov c\ov d}\tilde G^{\ov b\un d\un a\un b}-\tfrac{1}{4}D^{\ov b}F^{\un b\ov c\ov d}\tilde G^{\ov a\un d\un a\un c}-\tfrac{5}{2}D^{\ov b}F^{\un c\ov c\ov d}G^{\ov a\un b\un a\un d}-\tfrac{45}{2}D^{\un a}F^{\un d\ov a\ov d}G^{\ov b\un b\ov c\un c}+\tfrac{3}{4}D^{\un c}F^{\un a\ov a\ov b}G^{\ov c\un b\ov d\un d}-\tfrac{37}{2}D^{\un c}F^{\un a\ov a\ov d}G^{\ov b\un b\ov c\un d}-D^{\un c}F^{\un b\ov a\ov b}G^{\ov c\un a\ov d\un d}\big)+G_{\ov c\un c\ov d\un d}\big(F^{\un a\ov a\ov d}\{-15D^{\un b}D^{\un c}F^{\un d\ov b\ov c}-12D^{\un c}D^{\un b}F^{\un d\ov b\ov c}+7D^{\un c}D^{\un d}F^{\un b\ov b\ov c}+13D^{\un d}D^{\un c}F^{\un b\ov b\ov c}\}+F^{\ov a\un a\un d}\{2D^{\ov b}D^{\un b}F^{\un c\ov c\ov d}-4D^{\ov b}D^{\un c}F^{\un b\ov c\ov d}\}+F^{\un a\ov a\ov b}\{-\tfrac{1}{8}D^{\un d}D^{\un b}F^{\un c\ov c\ov d}+\tfrac{1}{4}D^{\un d}D^{\un c}F^{\un b\ov c\ov d}\}+D^{\un c}F^{\un d\ov b\ov c}\{2D^{\un a}F^{\un b\ov a\ov d}-2D^{\un b}F^{\un a\ov a\ov d}\}+D^{\un d}F^{\un a\ov a\ov d}\{\tfrac{83}{2}D^{\un b}F^{\un c\ov b\ov c}-\tfrac{93}{2}D^{\un c}F^{\un b\ov b\ov c}\}-11F^{\ov b\un a\un d}D^{\un b}D^{\ov a}F^{\un c\ov c\ov d}+\tfrac{1}{2}F^{\ov d\un a\un b}D^{\un d}D^{\ov c}F^{\un c\ov a\ov b}-2D^{\ov a}F^{\un a\ov c\ov d}D^{\ov b}F^{\un b\un c\un d}-2D^{\ov c}F^{\un a\ov a\ov b}D^{\un c}F^{\ov d\un b\un d}+4D^{\ov d}F^{\un a\ov a\ov b}D^{\un c}F^{\ov c\un b\un d}\big)+F^{\un b\ov a}{}_{\ov c}\big(D_{\ov d}F_{\un c}{}^{\ov b}{}_{\ov e}\{4\tilde G^{\ov e\ov c\un a\ov d\un c}+G^{\un c\ov e\ov c\ov d\un a}+8G^{\un c\ov d\un a\ov e\ov c}\}+G^{\ov c}{}_{\ov d\ov e\un c}\{-\tfrac{3}{2}D^{\ov e}D^{\un a}F^{\un c\ov b\ov d}+\tfrac{9}{4}D^{\ov e}D^{\un c}F^{\un a\ov b\ov d}-9D^{\un a}D^{\ov e}F^{\un c\ov b\ov d}\}+D^{\ov b}F_{\un c\ov d\ov e}\{-G^{\un a\ov c\un c\ov e\ov d}+\tfrac{5}{2}G^{\un c\ov c\un a\ov e\ov d}\}+G_{\ov d\ov e}{}^{\ov b}{}_{\un c}\{D^{\un a}D^{\ov c}F^{\un c\ov d\ov e}-\tfrac{5}{2}D^{\un c}D^{\ov c}F^{\un a\ov d\ov e}\}+G^{\ov c\un a}{}_{\ov d\un c}\{-2D_{\un d}D^{\un c}F^{\un d\ov b\ov d}+D_{\un d}D^{\un d}F^{\un c\ov b\ov d}\}-\tfrac{1}{2}D_{\un c}F^{\ov c}{}_{\un d}{}^{\un c}G^{\ov b\un a\un d}-2D_{\un c}F_{\un d}{}^{\ov b}{}_{\ov d}G^{\un d\ov d\ov c\un a\un c}+\tfrac{1}{2}D_{\un c}D^{\ov c}F^{\un c}{}_{\ov d\ov e}G^{\ov d\ov e\ov b\un a}+2D_{\un c}D_{\ov d}F^{\un c\ov c}{}_{\ov e}G^{\ov b\ov e\ov d\un a}\big)+D_{\ov c}F_{\un c\ov d\ov e}\big(G^{\ov d\ov e\ov b\un c}\{-D^{\un a}F^{\un b\ov a\ov c}+D^{\un b}F^{\un a\ov a\ov c}\}-\tfrac{1}{8}F^{\un a\ov a\ov b}G^{\un c\ov c\un b\ov e\ov d}-6D^{\ov a}F^{\un b\ov d\ov e}G^{\ov b\un a\ov c\un c}-4D^{\ov a}F^{\un c\ov d\ov e}G^{\ov b\un a\ov c\un b}-6D^{\ov b}F^{\un a\ov d\ov e}G^{\ov a\un b\ov c\un c}-2D^{\ov b}F^{\un c\ov d\ov e}G^{\ov a\un b\ov c\un a}-2D^{\ov c}F^{\un a\ov a\ov b}G^{\ov d\un b\ov e\un c}+28D^{\ov c}F^{\un a\ov a\ov e}G^{\ov b\un b\ov d\un c}-\tfrac{23}{8}D^{\ov c}F^{\un a\ov d\ov e}G^{\ov a\un b\ov b\un c}-\tfrac{49}{2}D^{\ov c}F^{\un b\ov a\ov e}G^{\ov b\un a\ov d\un c}+3D^{\ov c}F^{\un b\ov d\ov e}G^{\ov a\un a\ov b\un c}-D^{\un c}F^{\un b\ov a\ov b}G^{\ov d\ov e\ov c\un a}-6D^{\un c}F^{\un b\ov a\ov c}G^{\ov d\ov e\ov b\un a}\big)+G_{\ov c\ov d\ov e\un c}\big(F^{\un a\ov a\ov d}\{-10D^{\ov e}D^{\un b}F^{\un c\ov b\ov c}+\tfrac{23}{4}D^{\ov e}D^{\un c}F^{\un b\ov b\ov c}-15D^{\un b}D^{\ov e}F^{\un c\ov b\ov c}\}+D^{\ov a}F^{\un b\ov c\ov d}\{3D^{\un a}F^{\un c\ov b\ov e}-\tfrac{11}{2}D^{\un c}F^{\un a\ov b\ov e}\}+D^{\ov e}F^{\un a\ov a\ov d}\{-6D^{\un b}F^{\un c\ov b\ov c}+\tfrac{87}{4}D^{\un c}F^{\un b\ov b\ov c}\}+D^{\ov e}F^{\un b\ov a\ov d}\{\tfrac{1}{2}D^{\un a}F^{\un c\ov b\ov c}-\tfrac{77}{4}D^{\un c}F^{\un a\ov b\ov c}\}-2F^{\ov a\un a\un c}D^{\ov b}D^{\ov e}F^{\un b\ov c\ov d}-2F^{\ov b\un b\un c}D^{\ov a}D^{\ov e}F^{\un a\ov c\ov d}+\tfrac{1}{8}F^{\un a\ov a\ov b}D^{\un c}D^{\ov e}F^{\un b\ov c\ov d}-\tfrac{7}{2}D^{\ov c}F^{\un a\ov a\ov b}D^{\ov e}F^{\ov d\un b\un c}\big)+D_{\un c}F_{\ov c\un d}{}^{\un c}\big(G^{\ov a}{}_{\un e}{}^{\ov b\un d}\{2D^{\ov c}F^{\un a\un b\un e}+2D^{\un e}F^{\ov c\un a\un b}\}-\tfrac{3}{8}F^{\un a\ov a\ov b}G^{\ov c\un b\un d}-\tfrac{1}{4}D^{\ov c}F^{\un a\ov a\ov b}G^{\un b\un d}+4D^{\ov c}F^{\un a\ov a}{}_{\ov d}G^{\ov b\un d\ov d\un b}+2D^{\ov c}F^{\un a\ov b}{}_{\ov d}G^{\ov a\un b\ov d\un d}-2D^{\ov c}F^{\un b\ov a}{}_{\ov d}G^{\ov b\un a\ov d\un d}+2D^{\ov c}F^{\un b\ov b}{}_{\ov d}G^{\ov a\un d\ov d\un a}+D^{\ov c}F_{\ov d}{}^{\un a\un b}G^{\ov a\ov b\ov d\un d}-D_{\un e}F^{\ov c\un a\un e}G^{\ov a\un d\ov b\un b}+4D_{\un e}F^{\ov c\un b\un e}G^{\ov a\un d\ov b\un a}-D_{\un e}F^{\un d\ov a\ov b}G^{\ov c\un e\un a\un b}\big)+D_{\ov c}F_{\un c}{}^{\ov b}{}_{\ov d}\big(F^{\un a\ov a}{}_{\ov e}\{-12\tilde G^{\ov d\ov e\un b\ov c\un c}-24G^{\un c\ov c\un b\ov d\ov e}\}+D_{\un d}F^{\ov c\un b\un c}\{8G^{\ov a\un a\ov d\un d}+4G^{\ov a\un d\ov d\un a}\}+D_{\un d}F^{\un d\ov a\ov d}\{2G^{\ov c\un a\un b\un c}+2\tilde G^{\ov c\un b\un a\un c}\}+G^{\ov c\un a\un c}{}_{\un d}\{10D^{\un b}F^{\un d\ov a\ov d}-2D^{\un d}F^{\un b\ov a\ov d}\}-3F^{\ov c\un a\un b}G^{\ov a\ov d\un c}-2D_{\un d}F^{\ov c\un a\un c}G^{\ov a\un b\ov d\un d}+D_{\un d}F^{\un c\ov a\ov d}G^{\ov c\un d\un a\un b}+12D_{\ov e}F^{\un a\ov a\ov d}G^{\ov c\un c\ov e\un b}\big)+G_{\un c\un d}\big(F^{\ov a\un d}{}_{\un e}\{\tfrac{1}{2}D^{\un a}D^{\un b}F^{\ov b\un c\un e}+D^{\un a}D^{\un e}F^{\ov b\un b\un c}-\tfrac{1}{2}D^{\un b}D^{\un a}F^{\ov b\un c\un e}-D^{\un b}D^{\un e}F^{\ov b\un a\un c}\}+D^{\un a}F^{\un d\ov b}{}_{\ov c}\{\tfrac{5}{2}D^{\un b}F^{\un c\ov a\ov c}-\tfrac{23}{8}D^{\un c}F^{\un b\ov a\ov c}\}+D^{\un d}F^{\un a\ov b}{}_{\ov c}\{-\tfrac{9}{2}D^{\un b}F^{\un c\ov a\ov c}+\tfrac{23}{4}D^{\un c}F^{\un b\ov a\ov c}\}+\tfrac{1}{4}F_{\ov c}{}^{\un a\un b}D^{\un c}D^{\ov c}F^{\un d\ov a\ov b}-2D^{\ov a}F_{\ov c}{}^{\un a\un d}D^{\ov b}F^{\ov c\un b\un c}+\tfrac{7}{2}D_{\ov c}F^{\ov a\un b\un c}D^{\ov c}F^{\ov b\un a\un d}\big)+G^{\ov a}{}_{\ov c\un c}\big(-2G^{\un b\ov b\ov c\un a\un c}-4G^{\un c\ov b\ov c\un a\un b}-2G^{\un a\ov b\un c\ov c\un b}+2G^{\un a\ov c\un c\ov b\un b}-2G^{\un b\ov b\un c\ov c\un a}-2G^{\un b\ov c\un c\ov b\un a}+G^{\un c\ov b\un a\ov c\un b}+\tfrac{1}{2}G^{\un c\ov b\un b\ov c\un a}-\tfrac{3}{2}G^{\un c\ov c\un a\ov b\un b}+3G^{\un c\ov c\un b\ov b\un a}\big)+G_{\un c\ov c\un d}{}^{\ov b\un b}\big(2G^{\un d\ov c\ov a\un a\un c}+11G^{\un a\ov a\un d\ov c\un c}-3G^{\un a\ov c\un c\ov a\un d}+\tfrac{7}{2}G^{\un a\ov c\un d\ov a\un c}+\tfrac{13}{2}G^{\un c\ov a\un a\ov c\un d}+2G^{\un c\ov a\un d\ov c\un a}-4G^{\un c\ov c\un d\ov a\un a}-\tfrac{39}{2}G^{\un d\ov a\un a\ov c\un c}-2G^{\un d\ov a\un c\ov c\un a}+4G^{\un d\ov c\un c\ov a\un a}\big)+D^{\ov a}F_{\un c\ov c\ov d}\big(G^{\ov c\ov d\ov b}{}_{\un d}\{D^{\un a}F^{\un b\un c\un d}-D^{\un b}F^{\un a\un c\un d}\}+G^{\ov c\ov d}{}_{\ov e}{}^{\un a}\{3D^{\un b}F^{\un c\ov b\ov e}-2D^{\un c}F^{\un b\ov b\ov e}\}+G^{\ov c}{}_{\ov e}{}^{\ov b\un c}\{4D^{\un a}F^{\un b\ov d\ov e}-4D^{\un b}F^{\un a\ov d\ov e}\}+G^{\ov d}{}_{\ov e}{}^{\ov b\un b}\{-4D^{\un a}F^{\un c\ov c\ov e}+9D^{\un c}F^{\un a\ov c\ov e}\}+D^{\ov b}F^{\un b\ov c\ov d}G^{\un a\un c}\big)+D^{\ov b}F_{\un c\ov c\ov d}\big(D^{\ov a}F^{\un a\ov c}{}_{\ov e}\{-20G^{\ov d\un b\ov e\un c}+10G^{\ov d\un c\ov e\un b}\}+D^{\un b}F_{\un d}{}^{\ov c\ov d}\{-\tfrac{5}{2}G^{\ov a\un a\un c\un d}-\tfrac{3}{2}\tilde G^{\ov a\un d\un a\un c}\}+\tfrac{5}{2}F^{\un a\ov a}{}_{\ov e}G^{\un b\ov e\un c\ov d\ov c}+D^{\ov a}F^{\un a\ov c\ov d}G^{\un b\un c}+D^{\un a}F_{\un d}{}^{\ov c\ov d}G^{\ov a\un b\un c\un d}+4D_{\ov e}F^{\un a\ov c\ov d}G^{\ov a\un b\ov e\un c}-8D_{\ov e}F^{\un b\ov c\ov d}G^{\ov a\un a\ov e\un c}\big)+G^{\un b\ov b}{}_{\un c\ov c\un d}\big(-12G^{\un a\ov c\ov a\un c\un d}+4G^{\un d\ov c\ov a\un a\un c}-6G^{\un a\ov a\un c\ov c\un d}+12G^{\un a\ov a\un d\ov c\un c}-12G^{\un c\ov a\un d\ov c\un a}-\tfrac{25}{2}G^{\un c\ov c\un d\ov a\un a}-18G^{\un d\ov a\un a\ov c\un c}+4G^{\un d\ov a\un c\ov c\un a}+27G^{\un d\ov c\un c\ov a\un a}\big)+G_{\ov c\un c}{}^{\un b}\big(-\tfrac{13}{4}G^{\ov c\ov a\un c\ov b\un a}-\tfrac{19}{8}G^{\ov c\ov b\un a\ov a\un c}-\tilde G^{\ov b\ov a\un a\ov c\un c}+\tilde G^{\ov b\ov a\un c\ov c\un a}+\tfrac{3}{4}G^{\un a\ov b\ov a\ov c\un c}-\tfrac{3}{8}G^{\un c\ov b\ov a\ov c\un a}+\tfrac{3}{4}G^{\un a\ov c\un c\ov b\ov a}-\tfrac{3}{4}G^{\un c\ov c\un a\ov b\ov a}\big)+G_{\un c}{}^{\ov a\un b}{}_{\ov c\un d}\big(-\tfrac{15}{2}G^{\un a\ov b\ov c\un d\un c}+\tfrac{15}{2}G^{\un c\ov b\ov c\un d\un a}+2G^{\un d\ov b\ov c\un c\un a}+8G^{\un c\ov b\un a\ov c\un d}-10G^{\un c\ov b\un d\ov c\un a}-\tfrac{17}{2}G^{\un c\ov c\un d\ov b\un a}+6G^{\un d\ov b\un c\ov c\un a}+\tfrac{45}{2}G^{\un d\ov c\un c\ov b\un a}\big)+G_{\ov c\ov d\un c}{}^{\ov b\un b}\big(27G^{\ov c\ov a\un a\ov d\un c}-14G^{\ov c\ov a\un c\ov d\un a}-13G^{\ov c\ov d\un a\ov a\un c}+24G^{\ov c\ov d\un c\ov a\un a}-20\tilde G^{\ov d\ov a\un a\ov c\un c}-9G^{\un c\ov d\ov a\ov c\un a}-16G^{\un c\ov c\un a\ov d\ov a}\big)+\tilde G_{\ov c\ov d\un c}{}^{\ov a\un b}\big(12G^{\ov b\ov c\un a\ov d\un c}-8G^{\ov b\ov c\un c\ov d\un a}+6\tilde G^{\ov d\ov c\un c\ov b\un a}+3G^{\un a\ov d\ov c\ov b\un c}-\tfrac{11}{2}G^{\un c\ov d\ov c\ov b\un a}+3G^{\un a\ov b\un c\ov d\ov c}-\tfrac{11}{2}G^{\un c\ov b\un a\ov d\ov c}\big)+G_{\ov c}{}^{\un b}{}_{\ov d\un c}\big(F^{\un a\ov a\ov b}\{-\tfrac{3}{4}D_{\un d}D^{\un c}F^{\un d\ov c\ov d}+\tfrac{3}{8}D_{\un d}D^{\un d}F^{\un c\ov c\ov d}\}+D_{\un d}F^{\un d\ov a\ov b}\{\tfrac{1}{4}D^{\un a}F^{\un c\ov c\ov d}-\tfrac{1}{2}D^{\un c}F^{\un a\ov c\ov d}\}-6F^{\ov b\un c}{}_{\un d}D^{\un d}D^{\ov a}F^{\un a\ov c\ov d}-2D^{\ov a}F^{\un a\ov c\ov d}D_{\un d}F^{\ov b\un c\un d}-4D^{\un a}F_{\un d}{}^{\ov a\ov c}D^{\un c}F^{\un d\ov b\ov d}\big)+G^{\un b}{}_{\ov c\un c}{}^{\ov a}{}_{\un d}\big(-4G^{\un a\ov b\un c\ov c\un d}-8G^{\un a\ov c\un c\ov b\un d}+2G^{\un c\ov b\un d\ov c\un a}+10G^{\un c\ov c\un a\ov b\un d}+11G^{\un c\ov c\un d\ov b\un a}+2G^{\un d\ov b\un c\ov c\un a}-\tfrac{23}{2}G^{\un d\ov c\un c\ov b\un a}\big)+G_{\un c}{}^{\un a}{}_{\un d}\big(-\tfrac{1}{2}G^{\un b\ov b\ov a\un c\un d}+\tfrac{1}{2}G^{\un c\ov b\ov a\un b\un d}-\tfrac{1}{4}G^{\un d\ov b\ov a\un c\un b}-\tfrac{11}{4}G^{\un b\ov a\un c\ov b\un d}+\tfrac{7}{4}G^{\un c\ov a\un b\ov b\un d}-\tfrac{1}{2}G^{\un c\ov b\un d\ov a\un b}+\tfrac{19}{8}G^{\un d\ov b\un c\ov a\un b}\big)+G_{\un c}{}^{\un b}{}_{\un d}\big(\tfrac{1}{2}G^{\un a\ov b\ov a\un c\un d}-\tfrac{1}{2}G^{\un c\ov b\ov a\un a\un d}-\tfrac{1}{4}G^{\un d\ov b\ov a\un a\un c}-2G^{\un a\ov b\un c\ov a\un d}+\tfrac{7}{4}G^{\un c\ov b\un a\ov a\un d}+\tfrac{1}{2}G^{\un c\ov b\un d\ov a\un a}-\tfrac{11}{4}G^{\un d\ov b\un c\ov a\un a}\big)+G_{\un c\un d}{}^{\un b}\big(\tfrac{1}{8}G^{\un d\ov b\ov a\un a\un c}+\tfrac{1}{4}G^{\un a\ov a\un c\ov b\un d}+G^{\un a\ov a\un d\ov b\un c}+\tfrac{3}{4}G^{\un c\ov a\un d\ov b\un a}-\tfrac{1}{4}G^{\un c\ov b\un a\ov a\un d}-\tfrac{3}{4}G^{\un d\ov a\un c\ov b\un a}+\tfrac{7}{4}G^{\un d\ov b\un a\ov a\un c}\big)+F^{\ov a}{}_{\un c\un d}\big(G^{\un d}{}_{\un e}{}^{\un c}\{D^{\un a}F^{\ov b\un b\un e}-D^{\un b}F^{\ov b\un a\un e}\}-D^{\ov b}F^{\un b}{}_{\ov c\ov d}G^{\un d\ov d\un c\ov c\un a}-D^{\un d}F^{\ov b\un a}{}_{\un e}G^{\un b\un e\un c}+D^{\un d}F^{\ov b\un b}{}_{\un e}G^{\un a\un e\un c}-8D^{\un d}F^{\un b}{}_{\ov c\ov d}G^{\ov b\ov d\un a\ov c\un c}\big)+F^{\un a\ov a}{}_{\ov c}\big(D^{\un b}D_{\un c}F_{\un d}{}^{\ov c}{}_{\ov d}\{-\tfrac{11}{2}G^{\ov b\un c\ov d\un d}+9G^{\ov b\un d\ov d\un c}\}+G^{\ov b\un b}{}_{\ov d\un c}\{-2D_{\un d}D^{\un c}F^{\un d\ov c\ov d}+D_{\un d}D^{\un d}F^{\un c\ov c\ov d}\}-18D_{\un c}F_{\un d}{}^{\ov b}{}_{\ov d}G^{\un d\ov d\un b\ov c\un c}-\tfrac{5}{2}D^{\un b}D^{\ov c}F_{\un c\ov d\ov e}G^{\ov d\ov e\ov b\un c}\big)+D_{\un c}F_{\un d}{}^{\ov a\ov b}\big(D_{\un e}F_{\ov c}{}^{\un a\un d}\{-G^{\ov c\un c\un b\un e}-G^{\ov c\un e\un b\un c}\}+G_{\ov c\un e}{}^{\un a\un b}\{D^{\un c}F^{\ov c\un d\un e}+D^{\un e}F^{\ov c\un c\un d}\}+\tfrac{1}{4}F_{\ov c}{}^{\un a\un b}G^{\ov c\un c\un d}-D^{\un a}F_{\ov c}{}^{\un d}{}_{\un e}G^{\ov c\un c\un b\un e}\big)+D_{\un c}F_{\un d}{}^{\ov a}{}_{\ov c}\big(F_{\ov d}{}^{\un a\un b}\{2G^{\un d\ov b\ov c\ov d\un c}-2G^{\un c\ov d\un d\ov b\ov c}\}+G^{\ov b\un b}{}_{\ov d}{}^{\un c}\{-\tfrac{27}{2}D^{\un a}F^{\un d\ov c\ov d}+18D^{\un d}F^{\un a\ov c\ov d}\}-4D^{\un c}F^{\un a\ov c}{}_{\ov d}G^{\ov b\un b\ov d\un d}+6D_{\ov d}F^{\un a\ov b\ov c}G^{\ov d\un d\un b\un c}\big)+G^{\ov a}{}_{\ov c\un c\ov d}{}^{\un a}\big(-12G^{\ov b\ov c\un b\ov d\un c}+6G^{\ov b\ov d\un b\ov c\un c}-6G^{\un b\ov d\ov c\ov b\un c}+4G^{\un c\ov d\ov c\ov b\un b}-6G^{\un b\ov b\un c\ov d\ov c}+4G^{\un c\ov b\un b\ov d\ov c}\big)+\tilde G^{\ov b}{}_{\ov c}{}^{\un b}{}_{\ov d\un c}\big(-6G^{\ov d\ov a\un c\ov c\un a}+18G^{\ov d\ov c\un c\ov a\un a}-18\tilde G^{\ov c\ov a\un a\ov d\un c}+8G^{\un a\ov c\ov a\ov d\un c}+8G^{\un a\ov d\un c\ov c\ov a}-13G^{\un c\ov d\un a\ov c\ov a}\big)+G_{\ov c}{}^{\un a}{}_{\un c}\big(-\tfrac{29}{8}G^{\ov c\ov a\un b\ov b\un c}+\tfrac{1}{2}G^{\ov c\ov a\un c\ov b\un b}+\tfrac{3}{4}G^{\un b\ov b\ov a\ov c\un c}-3G^{\un b\ov b\ov c\ov a\un c}-\tfrac{1}{4}G^{\un c\ov b\ov a\ov c\un b}-\tfrac{3}{8}G^{\un b\ov c\un c\ov b\ov a}\big)+G_{\ov c}{}^{\un b}{}_{\un c}\big(F^{\ov a\un a\un c}D_{\un d}F^{\un d\ov b\ov c}-\tfrac{1}{4}G^{\ov c\ov a\un c\ov b\un a}-\tfrac{31}{8}G^{\ov c\ov b\un a\ov a\un c}-\tfrac{5}{8}G^{\un a\ov b\ov a\ov c\un c}+2G^{\un a\ov c\ov a\ov b\un c}-\tfrac{3}{8}G^{\un c\ov b\ov a\ov c\un a}\big)+G^{\un b}{}_{\ov c}{}^{\ov a}{}_{\ov d\un c}\big(13G^{\ov d\ov b\un c\ov c\un a}-19\tilde G^{\ov b\ov c\un a\ov d\un c}+6G^{\un a\ov b\ov c\ov d\un c}-8G^{\un c\ov b\ov c\ov d\un a}+6G^{\un a\ov d\un c\ov b\ov c}-8G^{\un c\ov d\un a\ov b\ov c}\big)+G^{\un b}{}_{\ov c\ov d}{}^{\ov a}{}_{\un c}\big(6G^{\ov b\ov c\un a\ov d\un c}+\tfrac{11}{2}\tilde G^{\ov d\ov c\un c\ov b\un a}+2G^{\un a\ov d\ov c\ov b\un c}-3G^{\un c\ov d\ov c\ov b\un a}+2G^{\un a\ov b\un c\ov d\ov c}-3G^{\un c\ov b\un a\ov d\ov c}\big)+G^{\un b\ov a}{}_{\un c\ov c\ov d}\big(11G^{\ov b\ov c\un a\ov d\un c}+\tfrac{11}{2}\tilde G^{\ov d\ov c\un c\ov b\un a}+2G^{\un a\ov d\ov c\ov b\un c}-3G^{\un c\ov d\ov c\ov b\un a}+2G^{\un a\ov b\un c\ov d\ov c}-3G^{\un c\ov b\un a\ov d\ov c}\big)+G^{\un b}{}_{\ov c\un c}{}^{\ov b}{}_{\ov d}\big(6G^{\ov c\ov a\un c\ov d\un a}-15G^{\ov c\ov d\un c\ov a\un a}-4G^{\un a\ov d\ov a\ov c\un c}+6G^{\un c\ov d\ov a\ov c\un a}-4G^{\un a\ov c\un c\ov d\ov a}+6G^{\un c\ov c\un a\ov d\ov a}\big)+G_{\un c\un d}{}^{\un a}\big(-\tfrac{3}{4}G^{\un b\ov a\un c\ov b\un d}-\tfrac{7}{4}G^{\un b\ov a\un d\ov b\un c}-\tfrac{3}{8}G^{\un c\ov a\un d\ov b\un b}+\tfrac{7}{8}G^{\un c\ov b\un b\ov a\un d}+\tfrac{3}{8}G^{\un d\ov a\un c\ov b\un b}-\tfrac{5}{4}G^{\un d\ov b\un b\ov a\un c}\big)+D_{\ov c}F_{\ov d}{}^{\un b}{}_{\un c}\big(G^{\ov a\ov b\ov d}{}_{\un d}\{-D^{\un a}F^{\ov c\un c\un d}+D^{\un c}F^{\ov c\un a\un d}\}-2D^{\ov c}F^{\ov d\un a}{}_{\un d}G^{\ov a\un d\ov b\un c}-8D^{\ov c}F^{\ov d\un c}{}_{\un d}G^{\ov a\un d\ov b\un a}+7D^{\ov d}F^{\un a\ov a}{}_{\ov e}G^{\ov b\ov e\ov c\un c}\big)+G_{\ov c}{}^{\ov b}{}_{\un c}\big(2G^{\un b\ov c\ov a\un a\un c}-2G^{\un a\ov c\un b\ov a\un c}-2G^{\un b\ov c\un c\ov a\un a}-\tfrac{3}{2}G^{\un c\ov c\un a\ov a\un b}+3G^{\un c\ov c\un b\ov a\un a}\big)+G_{\ov c}{}^{\ov a}{}_{\un c\ov d}{}^{\un b}\big(40G^{\ov c\ov b\un a\ov d\un c}-6G^{\ov c\ov b\un c\ov d\un a}+34G^{\ov c\ov d\un c\ov b\un a}-6G^{\un a\ov b\ov d\ov c\un c}-6G^{\un a\ov c\un c\ov b\ov d}\big)+G_{\ov c\un c}{}^{\un a}\big(\tfrac{21}{8}G^{\ov c\ov a\un c\ov b\un b}+\tilde G^{\ov b\ov a\un b\ov c\un c}-G^{\un b\ov b\ov a\ov c\un c}-G^{\un b\ov c\un c\ov b\ov a}+G^{\un c\ov c\un b\ov b\ov a}\big)+G_{\un c\ov c}{}^{\un b}{}_{\ov d}{}^{\ov a}\big(20G^{\ov c\ov b\un a\ov d\un c}+24G^{\ov c\ov d\un c\ov b\un a}+12\tilde G^{\ov b\ov d\un a\ov c\un c}-4G^{\un a\ov b\ov d\ov c\un c}-4G^{\un a\ov c\un c\ov b\ov d}\big)+G_{\un c}{}^{\ov a\un a}{}_{\ov c\un d}\big(12G^{\un b\ov b\ov c\un d\un c}-4G^{\un b\ov c\un d\ov b\un c}+8G^{\un c\ov b\un d\ov c\un b}+8G^{\un d\ov b\un b\ov c\un c}-4G^{\un d\ov b\un c\ov c\un b}\big)+G^{\ov a}{}_{\ov c\ov d\un c}\big(D^{\ov d}F^{\un a\ov b}{}_{\ov e}\{-3D^{\un b}F^{\un c\ov c\ov e}+\tfrac{27}{2}D^{\un c}F^{\un b\ov c\ov e}\}+D^{\ov d}F^{\un b\ov b}{}_{\ov e}\{\tfrac{5}{2}D^{\un a}F^{\un c\ov c\ov e}-\tfrac{31}{4}D^{\un c}F^{\un a\ov c\ov e}\}\big)+G_{\ov c\ov d}{}^{\ov a}{}_{\un c}\big(F^{\ov b\un c}{}_{\un d}\{\tfrac{1}{2}D^{\un a}D^{\un b}F^{\un d\ov c\ov d}-\tfrac{1}{2}D^{\un b}D^{\un a}F^{\un d\ov c\ov d}\}+F^{\ov b\un a}{}_{\un d}D^{\un b}D^{\un c}F^{\un d\ov c\ov d}-F^{\ov b\un b}{}_{\un d}D^{\un a}D^{\un c}F^{\un d\ov c\ov d}\big)+G^{\ov a}{}_{\ov c}{}^{\un b}{}_{\ov d\un c}\big(-12\tilde G^{\ov d\ov c\un c\ov b\un a}-4G^{\un a\ov d\ov c\ov b\un c}-6G^{\un a\ov b\un c\ov d\ov c}+11G^{\un c\ov b\un a\ov d\ov c}\big)+G^{\ov b}{}_{\ov c\un c\ov d}{}^{\un b}\big(16\tilde G^{\ov c\ov d\un c\ov a\un a}-6G^{\un c\ov c\ov d\ov a\un a}+4G^{\un a\ov a\un c\ov c\ov d}-6G^{\un c\ov a\un a\ov c\ov d}\big)+G_{\ov c\ov d}{}^{\un b\ov a}{}_{\un c}\big(40G^{\ov c\ov b\un a\ov d\un c}+34G^{\ov c\ov d\un c\ov b\un a}+8G^{\un c\ov b\ov d\ov c\un a}+8G^{\un c\ov c\un a\ov b\ov d}\big)+G_{\ov c}{}^{\un a}{}_{\ov d\un c}\big(D_{\un d}F^{\un d\ov a\ov b}\{\tfrac{1}{4}D^{\un b}F^{\un c\ov c\ov d}-\tfrac{1}{2}D^{\un c}F^{\un b\ov c\ov d}\}-F^{\ov b\un b\un c}D_{\un d}D^{\ov a}F^{\un d\ov c\ov d}-D^{\ov b}F^{\un b\ov c\ov d}D_{\un d}F^{\ov a\un c\un d}\big)+G_{\un c}{}^{\ov a\un b}{}_{\ov c\ov d}\big(-12G^{\ov b\ov c\un a\ov d\un c}-6\tilde G^{\ov d\ov c\un c\ov b\un a}+2G^{\un c\ov d\ov c\ov b\un a}+2G^{\un c\ov b\un a\ov d\ov c}\big)+G_{\un c}{}^{\ov a}{}_{\un d\ov c}{}^{\un b}\big(2G^{\un a\ov b\un d\ov c\un c}+2G^{\un c\ov b\un d\ov c\un a}-6G^{\un c\ov c\un d\ov b\un a}+6G^{\un d\ov c\un c\ov b\un a}\big)+G^{\un b}{}_{\un c\un d}\big(-\tfrac{1}{2}G^{\un a\ov b\ov a\un c\un d}+\tfrac{1}{2}G^{\un c\ov b\ov a\un a\un d}+\tfrac{5}{4}G^{\un c\ov a\un d\ov b\un a}-\tfrac{15}{4}G^{\un d\ov a\un c\ov b\un a}\big)+D_{\un c}F^{\un c}{}_{\ov c\ov d}\big(2D^{\ov c}F^{\un a\ov a}{}_{\ov e}G^{\ov b\ov e\ov d\un b}-2D_{\un d}F^{\un d\ov a\ov d}G^{\ov b\un a\ov c\un b}-\tfrac{3}{8}D_{\ov e}F^{\un a\ov a\ov b}G^{\ov c\ov d\ov e\un b}\big)+D_{\un c}F_{\un d}{}^{\ov b}{}_{\ov c}\big(F_{\ov d}{}^{\un a\un b}\{-2G^{\ov d\ov a\un c\ov c\un d}+4G^{\ov d\ov a\un d\ov c\un c}\}-D_{\ov d}F^{\un a\ov a\ov c}\tilde G^{\ov d\un b\un c\un d}\big)+G^{\ov a\ov b}{}_{\un c}\big(\tfrac{1}{2}G^{\un a\un c\un b}-\tfrac{1}{2}G^{\un b\un c\un a}-\tfrac{1}{2}G^{\un c\un a\un b}\big)+G_{\ov c}{}^{\ov a}{}_{\un c}\big(2G^{\un c\ov b\ov c\un a\un b}-2G^{\un a\ov c\un c\ov b\un b}-3G^{\un c\ov b\un a\ov c\un b}\big)+G^{\ov a}{}_{\ov c}{}^{\un a}{}_{\ov d\un c}\big(16G^{\ov b\ov c\un b\ov d\un c}-16G^{\ov b\ov d\un b\ov c\un c}+16G^{\un c\ov c\ov d\ov b\un b}\big)+G_{\ov c}{}^{\ov a\un b}{}_{\ov d\un c}\big(-\tfrac{61}{2}G^{\ov c\ov b\un a\ov d\un c}-\tfrac{55}{2}G^{\ov c\ov d\un c\ov b\un a}-21G^{\un c\ov b\ov d\ov c\un a}\big)+G_{\ov c}{}^{\ov b\un b}{}_{\ov d\un c}\big(-24G^{\ov c\ov a\un c\ov d\un a}-38\tilde G^{\ov d\ov a\un a\ov c\un c}-14G^{\un c\ov c\un a\ov d\ov a}\big)+G_{\ov c}{}^{\ov b}{}_{\un c\ov d}{}^{\un b}\big(16\tilde G^{\ov d\ov a\un a\ov c\un c}+8G^{\un c\ov d\ov a\ov c\un a}+8G^{\un c\ov c\un a\ov d\ov a}\big)+G_{\ov c\ov d\un c}{}^{\ov a\un b}\big(12\tilde G^{\ov b\ov d\un c\ov c\un a}+\tfrac{21}{2}G^{\un a\ov b\ov d\ov c\un c}+9G^{\un a\ov c\un c\ov b\ov d}\big)+G_{\un c\ov c\ov d}{}^{\ov a\un b}\big(-6\tilde G^{\ov d\ov c\un c\ov b\un a}+2G^{\un c\ov d\ov c\ov b\un a}+2G^{\un c\ov b\un a\ov d\ov c}\big)+G_{\un c\ov c}{}^{\un b\ov b}{}_{\ov d}\big(8\tilde G^{\ov d\ov a\un c\ov c\un a}-4G^{\un c\ov d\ov a\ov c\un a}-4G^{\un c\ov c\un a\ov d\ov a}\big)+G^{\un a\ov a}{}_{\un c\ov c\un d}\big(6G^{\un c\ov b\un b\ov c\un d}-4G^{\un c\ov b\un d\ov c\un b}-8G^{\un d\ov b\un b\ov c\un c}\big)+G_{\un c}{}^{\ov b\un a}{}_{\ov c\un d}\big(8G^{\un c\ov c\ov a\un b\un d}-10G^{\un b\ov a\un c\ov c\un d}-8G^{\un c\ov c\un b\ov a\un d}\big)+F^{\ov a\un a}{}_{\un c}G^{\ov b}{}_{\ov c\un d\ov d}{}^{\un c}\{7D^{\un b}F^{\un d\ov c\ov d}-12D^{\un d}F^{\un b\ov c\ov d}\}+F^{\ov a\un b}{}_{\un c}\big(D^{\ov b}F^{\un a}{}_{\ov c\ov d}G^{\ov c\ov d\un c}-\tfrac{11}{2}D_{\un d}F^{\un a\ov b}{}_{\ov c}G^{\ov c\un d\un c}\big)+D^{\ov a}F^{\un b}{}_{\ov c\ov d}\big(F^{\ov b\un a}{}_{\un c}G^{\ov d\ov c\un c}-5D_{\un c}F^{\un a\ov d}{}_{\ov e}G^{\ov c\ov e\ov b\un c}\big)+G^{\ov a}{}_{\ov c}{}^{\un b}\big(-2G^{\ov b\ov c\un a}+6G^{\ov c\ov b\un a}\big)+G^{\ov b}{}_{\ov c\un c}\big(2G^{\un a\ov c\ov a\un c\un b}-G^{\un a\ov a\un b\ov c\un c}\big)+G_{\ov c}{}^{\ov b\un b}\big(-2G^{\ov a\ov c\un a}+4G^{\ov c\ov a\un a}\big)+G^{\un a}{}_{\ov c\ov d}{}^{\ov a}{}_{\un c}\big(2G^{\un c\ov d\ov c\ov b\un b}+2G^{\un c\ov b\un b\ov d\ov c}\big)+G^{\un b}{}_{\ov c}{}^{\ov a}{}_{\un c\un d}\big(-G^{\un c\ov b\un d\ov c\un a}-3G^{\un d\ov c\un a\ov b\un c}\big)+G^{\un a\ov a}{}_{\un c\ov c\ov d}\big(2G^{\un c\ov d\ov c\ov b\un b}+2G^{\un c\ov b\un b\ov d\ov c}\big)+G^{\un b}{}_{\ov c\un c\ov d}{}^{\ov a}\big(-15\tilde G^{\ov b\ov d\un a\ov c\un c}+6\tilde G^{\ov b\ov d\un c\ov c\un a}\big)+G^{\un a\ov b}{}_{\un c\ov c\un d}\big(\tfrac{7}{2}G^{\un c\ov c\un d\ov a\un b}+6G^{\un d\ov c\un b\ov a\un c}\big)+G_{\un c}{}^{\ov a}{}_{\un d}{}^{\ov b\un b}\big(-\tfrac{3}{8}G^{\un a\un c\un d}+\tfrac{7}{8}G^{\un a\un d\un c}\big)+G_{\un c\ov c\un d}{}^{\ov b\un a}\big(-6G^{\un d\ov c\ov a\un b\un c}+16G^{\un d\ov c\un b\ov a\un c}\big)+2F^{\ov b}{}_{\un c\un d}D^{\ov a}F^{\un a}{}_{\ov c\ov d}G^{\un d\ov c\un c\ov d\un b}-D^{\un a}F_{\un c}{}^{\ov a\ov b}D_{\un d}F_{\ov c}{}^{\un c}{}_{\un e}G^{\ov c\un d\un b\un e}+\tfrac{1}{4}D_{\un c}F^{\un c\ov a\ov b}D_{\ov c}F^{\un b}{}_{\ov d\ov e}G^{\ov d\ov e\ov c\un a}+\tfrac{1}{2}D_{\un c}F^{\un c\ov a}{}_{\ov c}D^{\ov c}F^{\un a}{}_{\ov d\ov e}G^{\ov d\ov e\ov b\un b}+D_{\ov c}F_{\ov d}{}^{\un a}{}_{\un c}D^{\ov c}F^{\ov d\un c}{}_{\un d}G^{\ov a\un d\ov b\un b}+\tfrac{19}{4}G^{\ov a}{}_{\ov c\ov d\ov e}{}^{\un a}G^{\ov e\ov d\ov c\ov b\un b}-4G^{\ov b}{}_{\ov c\ov d}{}^{\ov a}{}_{\un c}G^{\un a\ov d\un c\ov c\un b}+\tfrac{1}{2}G_{\ov c}{}^{\ov b\ov a}{}_{\ov d}{}^{\un b}G^{\ov c\ov d\un a}+3G_{\ov c}{}^{\ov b}{}_{\ov d\ov e}{}^{\un b}G^{\ov e\ov d\ov a\ov c\un a}-\tfrac{11}{2}G_{\ov c\ov d\ov e}{}^{\ov a\un b}G^{\ov c\ov e\ov d\ov b\un a}-\tfrac{1}{4}G^{\ov b\ov a}{}_{\un c}G^{\un a\un b\un c}+15G^{\ov b}{}_{\ov c}{}^{\un b}{}_{\ov d\un c}G^{\un c\ov c\ov d\ov a\un a}-25G_{\ov c\ov d\un c}{}^{\ov a\un a}G^{\un b\ov b\ov d\ov c\un c}-10G_{\ov c\ov d\un c}{}^{\ov b\un a}G^{\un c\ov d\ov a\ov c\un b}-4\tilde G^{\ov b}{}_{\ov c\un c\ov d}{}^{\un b}G^{\un a\ov d\un c\ov c\ov a}-6\tilde G_{\ov c}{}^{\ov a}{}_{\un c\ov d}{}^{\un b}G^{\un c\ov d\un a\ov b\ov c}+G^{\ov a\un a}{}_{\un c}G^{\ov b\un b\un c}-\tfrac{1}{2}G^{\un a\ov b}{}_{\ov c\un c\un d}G^{\un c\ov c\un d\ov a\un b}+2G^{\un b\ov b}{}_{\ov c\un c\un d}G^{\un c\ov c\un d\ov a\un a}+4G_{\un c}{}^{\ov b}{}_{\ov c}{}^{\un b}{}_{\un d}G^{\un c\ov c\un a\ov a\un d}-9G_{\un c}{}^{\ov b}{}_{\ov c\un d}{}^{\un a}G^{\un b\ov a\un c\ov c\un d}-2G_{\un c\ov c}{}^{\ov a}{}_{\un d}{}^{\un b}G^{\un d\ov b\un c\ov c\un a}+2G_{\un c}{}^{\ov a}{}_{\un d\ov c}{}^{\un a}G^{\un d\ov b\un c\ov c\un b}\big]$\allowbreak\ 
$+F_{\un a\ov a\ov b}\big[F_{\un b}\big(G^{\ov b}{}_{\un c\ov c\un d}\{\tfrac{1}{4}D^{\un a}D^{\un b}D^{\un c}F^{\un d\ov a\ov c}-\tfrac{1}{2}D^{\un a}D^{\un b}D^{\un d}F^{\un c\ov a\ov c}-\tfrac{1}{2}D^{\un a}D^{\un c}D^{\un b}F^{\un d\ov a\ov c}+D^{\un a}D^{\un c}D^{\un d}F^{\un b\ov a\ov c}+\tfrac{1}{4}D^{\un c}D^{\un b}D^{\un a}F^{\un d\ov a\ov c}-D^{\un c}D^{\un d}D^{\un a}F^{\un b\ov a\ov c}+\tfrac{1}{2}D^{\un c}D^{\un d}D^{\un b}F^{\un a\ov a\ov c}\}+D^{\un a}D_{\ov c}F_{\un c}{}^{\ov b}{}_{\ov d}\{7G^{\ov c\ov d\un b\ov a\un c}+2\tilde G^{\ov d\ov a\un b\ov c\un c}-\tfrac{1}{2}G^{\un b\ov d\ov a\ov c\un c}+2G^{\un c\ov d\ov a\ov c\un b}-\tfrac{1}{2}G^{\un b\ov c\un c\ov d\ov a}+2G^{\un c\ov c\un b\ov d\ov a}\}+D_{\un c}D^{\ov b}F^{\un c}{}_{\ov c\ov d}\{3G^{\ov a\ov d\un a\ov c\un b}-\tfrac{3}{2}\tilde G^{\ov d\ov c\un b\ov a\un a}+\tfrac{3}{4}G^{\un b\ov d\ov c\ov a\un a}-\tfrac{3}{2}G^{\un a\ov a\un b\ov d\ov c}+\tfrac{3}{4}G^{\un b\ov a\un a\ov d\ov c}\}+D_{\un c}D_{\ov c}F^{\un b\ov b}{}_{\ov d}\{2G^{\ov c\ov a\un c\ov d\un a}+\tilde G^{\ov d\ov a\un a\ov c\un c}-2\tilde G^{\ov d\ov a\un c\ov c\un a}-3G^{\un a\ov d\ov a\ov c\un c}+\tfrac{1}{2}G^{\un c\ov c\un a\ov d\ov a}\}+D_{\un c}D_{\ov c}F^{\un c\ov a}{}_{\ov d}\{\tfrac{9}{2}G^{\ov c\ov b\un a\ov d\un b}-6G^{\ov c\ov b\un b\ov d\un a}+3\tilde G^{\ov b\ov d\un a\ov c\un b}-6\tilde G^{\ov b\ov d\un b\ov c\un a}-3G^{\un a\ov c\un b\ov b\ov d}\}+D_{\un c}D_{\ov c}F_{\un d}{}^{\ov a\ov b}\{F_{\ov d}{}^{\un b\un d}\big[\tfrac{1}{2}D^{\ov c}F^{\ov d\un a\un c}+\tfrac{1}{2}D^{\ov d}F^{\ov c\un a\un c}\big]+F_{\ov d}{}^{\un c\un d}\big[\tfrac{3}{2}D^{\ov c}F^{\ov d\un a\un b}+\tfrac{3}{2}D^{\ov d}F^{\ov c\un a\un b}\big]\}+\tilde G^{\ov b\ov a}{}_{\un c\ov c\un d}\{-\tfrac{1}{4}D^{\un c}D^{\un b}F^{\ov c\un a\un d}+\tfrac{1}{2}D^{\un c}D^{\un d}F^{\ov c\un a\un b}+\tfrac{1}{4}D^{\un d}D^{\un b}F^{\ov c\un a\un c}-\tfrac{1}{2}D^{\un d}D^{\un c}F^{\ov c\un a\un b}\}+G^{\ov a}{}_{\un c\ov c}{}^{\un b}\{-3D_{\un d}D^{\un c}D^{\un a}F^{\un d\ov b\ov c}+\tfrac{3}{2}D_{\un d}D^{\un c}D^{\un d}F^{\un a\ov b\ov c}+\tfrac{3}{2}D_{\un d}D^{\un d}D^{\un a}F^{\un c\ov b\ov c}-\tfrac{3}{4}D_{\un d}D^{\un d}D^{\un c}F^{\un a\ov b\ov c}\}+G_{\ov c\un c}{}^{\un a}{}_{\un d}\{-\tfrac{1}{4}D^{\un c}D^{\un b}D^{\ov c}F^{\un d\ov a\ov b}+\tfrac{1}{2}D^{\un c}D^{\un d}D^{\ov c}F^{\un b\ov a\ov b}+\tfrac{1}{4}D^{\un d}D^{\un b}D^{\ov c}F^{\un c\ov a\ov b}-\tfrac{1}{2}D^{\un d}D^{\un c}D^{\ov c}F^{\un b\ov a\ov b}\}+G^{\un a\ov b}{}_{\un c\ov c\un d}\{\tfrac{1}{4}D^{\un b}D^{\un c}F^{\un d\ov a\ov c}-\tfrac{1}{2}D^{\un b}D^{\un d}F^{\un c\ov a\ov c}-\tfrac{3}{2}D^{\un c}D^{\un b}F^{\un d\ov a\ov c}+3D^{\un c}D^{\un d}F^{\un b\ov a\ov c}\}+G_{\un c\ov c}{}^{\un b\ov a}{}_{\un d}\{\tfrac{1}{2}D^{\un c}D^{\un a}F^{\un d\ov b\ov c}-\tfrac{1}{4}D^{\un c}D^{\un d}F^{\un a\ov b\ov c}-3D^{\un d}D^{\un a}F^{\un c\ov b\ov c}+D^{\un d}D^{\un c}F^{\un a\ov b\ov c}\}+D^{\un a}D_{\ov c}F_{\un c}{}^{\ov a}{}_{\ov d}\{\tfrac{7}{2}G^{\ov c\ov b\un b\ov d\un c}-4G^{\ov c\ov b\un c\ov d\un b}-4\tilde G^{\ov b\ov d\un c\ov c\un b}\}+D_{\un c}D^{\ov b}F^{\un b}{}_{\ov c\ov d}\{\tfrac{1}{4}G^{\un c\ov d\ov c\ov a\un a}-G^{\un a\ov a\un c\ov d\ov c}+\tfrac{1}{4}G^{\un c\ov a\un a\ov d\ov c}\}+D_{\un c}D^{\un c}F_{\ov c}{}^{\un a}{}_{\un d}\{-\tfrac{3}{2}G^{\ov c\ov b\un b\ov a\un d}-\tfrac{3}{4}\tilde G^{\ov b\ov a\un b\ov c\un d}+\tfrac{3}{4}\tilde G^{\ov b\ov a\un d\ov c\un b}\}+D_{\un c}D_{\un d}F_{\ov c}{}^{\un a\un c}\{3G^{\ov c\ov b\un b\ov a\un d}+\tfrac{3}{2}\tilde G^{\ov b\ov a\un b\ov c\un d}-\tfrac{3}{2}\tilde G^{\ov b\ov a\un d\ov c\un b}\}+D_{\un c}D_{\ov c}F^{\un a\ov a}{}_{\ov d}\{\tfrac{5}{2}G^{\ov c\ov b\un c\ov d\un b}+\tfrac{7}{2}G^{\ov c\ov d\un b\ov b\un c}+2\tilde G^{\ov b\ov d\un b\ov c\un c}\}+D_{\un c}D_{\ov c}F^{\un a\ov b}{}_{\ov d}\{2\tilde G^{\ov d\ov a\un c\ov c\un b}-\tfrac{1}{2}G^{\un c\ov d\ov a\ov c\un b}-\tfrac{1}{2}G^{\un c\ov c\un b\ov d\ov a}\}+D_{\un c}D_{\ov c}F^{\un b\ov a}{}_{\ov d}\{\tfrac{3}{2}G^{\ov c\ov b\un a\ov d\un c}+2G^{\ov c\ov d\un c\ov b\un a}-2G^{\un a\ov c\un c\ov b\ov d}\}+D_{\un c}D_{\ov c}F^{\un c\ov b}{}_{\ov d}\{-6G^{\ov c\ov d\un b\ov a\un a}-6G^{\un a\ov d\ov a\ov c\un b}+\tfrac{3}{2}G^{\un b\ov c\un a\ov d\ov a}\}+G^{\ov b}{}_{\ov c\un c}\{\tfrac{3}{4}D^{\un b}D^{\un a}F^{\un c\ov a\ov c}-3D^{\un c}D^{\un a}F^{\un b\ov a\ov c}+\tfrac{3}{2}D^{\un c}D^{\un b}F^{\un a\ov a\ov c}\}+G^{\ov b\un b}{}_{\ov c\un c}\{-3D_{\un d}D^{\un c}D^{\un a}F^{\un d\ov a\ov c}+\tfrac{3}{2}D_{\un d}D^{\un c}D^{\un d}F^{\un a\ov a\ov c}+\tfrac{3}{4}D_{\un d}D^{\un d}D^{\un a}F^{\un c\ov a\ov c}\}+G_{\un c}{}^{\ov b\un b}{}_{\ov c\un d}\{\tfrac{1}{4}D^{\un c}D^{\un a}F^{\un d\ov a\ov c}-2D^{\un d}D^{\un a}F^{\un c\ov a\ov c}+D^{\un d}D^{\un c}F^{\un a\ov a\ov c}\}+F_{\un c\ov c\ov d}D_{\un d}F^{\ov b\un c\un d}\big[-\tfrac{3}{2}D^{\un a}D^{\ov a}F^{\un b\ov c\ov d}+\tfrac{3}{4}D^{\un b}D^{\ov a}F^{\un a\ov c\ov d}\big]+D^{\un a}D^{\ov a}F_{\un c\ov c\ov d}\{\tfrac{1}{4}G^{\un b\ov b\un c\ov d\ov c}-G^{\un c\ov b\un b\ov d\ov c}\}+D^{\un a}D_{\un c}F_{\un d}{}^{\ov b}{}_{\ov c}\{\tfrac{1}{4}G^{\un b\ov a\un c\ov c\un d}-\tfrac{1}{2}G^{\un b\ov a\un d\ov c\un c}\}+D^{\un b}D_{\ov c}F_{\un c}{}^{\ov a}{}_{\ov d}\{\tfrac{1}{2}G^{\un a\ov b\ov d\ov c\un c}+\tfrac{1}{2}G^{\un a\ov c\un c\ov b\ov d}\}+D_{\un c}D^{\ov a}F^{\un b}{}_{\ov c\ov d}\{G^{\ov b\ov c\un a\ov d\un c}+\tfrac{1}{2}\tilde G^{\ov d\ov c\un c\ov b\un a}\}+D_{\un c}D^{\un b}F_{\un d}{}^{\ov a\ov b}\{-\tfrac{1}{8}G^{\un a\un c\un d}+\tfrac{1}{16}G^{\un c\un a\un d}\}+D_{\un c}D^{\un b}F_{\un d}{}^{\ov b}{}_{\ov c}\{-\tfrac{1}{2}G^{\un a\ov a\un d\ov c\un c}+\tfrac{1}{4}G^{\un d\ov a\un a\ov c\un c}\}+D_{\un c}D^{\un c}F_{\un d}{}^{\ov a\ov b}\{-\tfrac{3}{8}G^{\un a\un b\un d}+\tfrac{3}{16}G^{\un b\un a\un d}\}+D_{\un c}D^{\un c}F_{\un d}{}^{\ov a}{}_{\ov c}\{-3G^{\un a\ov b\un b\ov c\un d}+\tfrac{3}{2}G^{\un b\ov b\un a\ov c\un d}\}+D_{\un c}D^{\un c}F_{\un d}{}^{\ov b}{}_{\ov c}\{-\tfrac{3}{2}G^{\un a\ov a\un d\ov c\un b}+\tfrac{3}{4}G^{\un d\ov a\un a\ov c\un b}\}+D_{\un c}D_{\un d}F^{\un b\ov a\ov b}\{\tfrac{1}{4}G^{\un a\un c\un d}-\tfrac{1}{8}G^{\un c\un a\un d}\}+D_{\un c}D_{\un d}F^{\un b\ov b}{}_{\ov c}\{G^{\un a\ov a\un d\ov c\un c}-\tfrac{1}{2}G^{\un d\ov a\un a\ov c\un c}\}+D_{\un c}D_{\un d}F^{\un c\ov a\ov b}\{\tfrac{3}{4}G^{\un a\un b\un d}-\tfrac{3}{8}G^{\un b\un a\un d}\}+D_{\un c}D_{\un d}F^{\un c\ov a}{}_{\ov c}\{6G^{\un a\ov b\un b\ov c\un d}-3G^{\un b\ov b\un a\ov c\un d}\}+D_{\un c}D_{\un d}F^{\un c\ov b}{}_{\ov c}\{3G^{\un a\ov a\un d\ov c\un b}-\tfrac{3}{2}G^{\un d\ov a\un a\ov c\un b}\}+D_{\un c}D_{\ov c}F_{\ov d}{}^{\un a\un b}\{-\tfrac{1}{2}G^{\ov c\ov b\ov a\ov d\un c}-\tfrac{1}{2}G^{\ov d\ov b\ov a\ov c\un c}\}+D_{\un c}D_{\ov c}F_{\ov d}{}^{\un a\un c}\{-\tfrac{3}{2}G^{\ov c\ov b\ov a\ov d\un b}-\tfrac{3}{2}G^{\ov d\ov b\ov a\ov c\un b}\}+D_{\ov c}D^{\un a}F_{\un c}{}^{\ov a}{}_{\ov d}\{G^{\un c\ov b\ov d\ov c\un b}+G^{\un c\ov c\un b\ov b\ov d}\}+D_{\ov c}D_{\un c}F^{\un a\ov a}{}_{\ov d}\{-\tfrac{1}{2}G^{\un c\ov b\ov d\ov c\un b}-\tfrac{1}{2}G^{\un c\ov c\un b\ov b\ov d}\}+D_{\un c}D^{\un c}D_{\ov c}F_{\un d}{}^{\ov a\ov b}\{-\tfrac{3}{4}G^{\ov c\un b\un a\un d}+\tfrac{3}{4}G^{\ov c\un d\un a\un b}\}+D_{\un c}D_{\un d}D_{\ov c}F^{\un c\ov a\ov b}\{\tfrac{3}{2}G^{\ov c\un b\un a\un d}-\tfrac{3}{2}G^{\ov c\un d\un a\un b}\}+G^{\ov a}{}_{\ov c\ov d}{}^{\un b}\{-3D_{\un c}D^{\un a}D^{\ov d}F^{\un c\ov b\ov c}+\tfrac{3}{2}D_{\un c}D^{\un c}D^{\ov d}F^{\un a\ov b\ov c}\}+G^{\ov b}{}_{\ov c\ov d}{}^{\un b}\{3D_{\un c}D^{\ov d}D^{\un a}F^{\un c\ov a\ov c}-\tfrac{3}{2}D_{\un c}D^{\ov d}D^{\un c}F^{\un a\ov a\ov c}\}+G^{\ov b}{}_{\ov c\ov d\un c}\{\tfrac{1}{2}D^{\un a}D^{\un b}D^{\ov d}F^{\un c\ov a\ov c}-D^{\un a}D^{\un c}D^{\ov d}F^{\un b\ov a\ov c}\}+G_{\ov c}{}^{\ov b}{}_{\un c}{}^{\ov a}{}_{\un d}\{\tfrac{1}{2}D^{\un a}D^{\un b}F^{\ov c\un c\un d}-D^{\un a}D^{\un c}F^{\ov c\un b\un d}\}+G_{\un c}{}^{\ov b\un a}{}_{\ov c\un d}\{\tfrac{1}{2}D^{\un c}D^{\un b}F^{\un d\ov a\ov c}-D^{\un c}D^{\un d}F^{\un b\ov a\ov c}\}+\tfrac{13}{16}D_{\un c}F^{\un c\ov a\ov b}D_{\ov c}F^{\un a}{}_{\ov d\ov e}D^{\ov c}F^{\un b\ov d\ov e}+2D_{\ov c}F_{\ov d}{}^{\un a\un b}D^{\ov c}D^{\ov d}F_{\un c}{}^{\ov a\ov b}F^{\un c}+\tfrac{1}{4}D^{\un b}D^{\ov b}F_{\un c\ov c\ov d}G^{\un a\ov a\un c\ov d\ov c}+\tfrac{1}{4}D_{\un c}D^{\ov a}F^{\un a}{}_{\ov c\ov d}G^{\un c\ov b\un b\ov d\ov c}+\tfrac{3}{2}D_{\un c}D_{\ov c}F^{\un a\un c}{}_{\un d}G^{\ov c\ov b\un b\ov a\un d}+\tfrac{1}{4}D_{\un c}D_{\ov c}F^{\un b\ov a\ov b}G^{\ov c\un c\un a}+\tfrac{3}{4}D_{\un c}D_{\ov c}F^{\un c\ov a\ov b}G^{\ov c\un b\un a}\big)+F_{\un b\ov c\ov d}\big(G_{\un c}{}^{\ov a\un a\ov d}{}_{\un d}\{2D^{\un b}D^{\un c}F^{\un d\ov b\ov c}-D^{\un b}D^{\un d}F^{\un c\ov b\ov c}+3D^{\un c}D^{\un b}F^{\un d\ov b\ov c}-\tfrac{5}{2}D^{\un c}D^{\un d}F^{\un b\ov b\ov c}-5D^{\un d}D^{\un b}F^{\un c\ov b\ov c}+D^{\un d}D^{\un c}F^{\un b\ov b\ov c}\}+D^{\un b}D_{\ov e}F_{\un c}{}^{\ov a\ov d}\{10G^{\ov e\ov b\un a\ov c\un c}+12G^{\ov e\ov c\un c\ov b\un a}+2\tilde G^{\ov b\ov c\un a\ov e\un c}-12G^{\un a\ov b\ov c\ov e\un c}\}+D_{\un c}D^{\ov a}F^{\un b\ov c}{}_{\ov e}\{-4\tilde G^{\ov d\ov e\un c\ov b\un a}+2G^{\un c\ov d\ov e\ov b\un a}-5G^{\un a\ov b\un c\ov d\ov e}+2G^{\un c\ov b\un a\ov d\ov e}\}+D_{\un c}D_{\un d}F^{\un a\ov c\ov d}\{\tfrac{1}{4}G^{\un c\ov b\ov a\un d\un b}-\tfrac{1}{4}G^{\un d\ov b\ov a\un c\un b}-\tfrac{3}{8}G^{\un c\ov b\un d\ov a\un b}+\tfrac{3}{8}G^{\un d\ov b\un c\ov a\un b}\}+G^{\ov a\ov d}{}_{\ov e\un c}\{3D^{\ov e}D^{\un a}D^{\un b}F^{\un c\ov b\ov c}-\tfrac{3}{2}D^{\ov e}D^{\un a}D^{\un c}F^{\un b\ov b\ov c}-\tfrac{3}{4}D^{\ov e}D^{\un c}D^{\un b}F^{\un a\ov b\ov c}-2D^{\un b}D^{\un c}D^{\ov e}F^{\un a\ov b\ov c}\}+G^{\ov d\ov a}{}_{\un c}\{-D^{\un b}D^{\un a}F^{\un c\ov b\ov c}-\tfrac{1}{2}D^{\un b}D^{\un c}F^{\un a\ov b\ov c}-\tfrac{3}{2}D^{\un c}D^{\un a}F^{\un b\ov b\ov c}+\tfrac{5}{2}D^{\un c}D^{\un b}F^{\un a\ov b\ov c}\}+G^{\ov a}{}_{\un c}{}^{\ov d}{}_{\un d}\{-4D^{\un a}D^{\un d}D^{\un b}F^{\un c\ov b\ov c}+2D^{\un a}D^{\un d}D^{\un c}F^{\un b\ov b\ov c}-2D^{\un b}D^{\un d}D^{\un a}F^{\un c\ov b\ov c}+D^{\un b}D^{\un d}D^{\un c}F^{\un a\ov b\ov c}\}+G_{\un c}{}^{\ov b}{}_{\un d}{}^{\ov d\ov c}\{-D^{\un c}D^{\un a}F^{\ov a\un b\un d}-\tfrac{1}{2}D^{\un c}D^{\un d}F^{\ov a\un a\un b}+D^{\un d}D^{\un a}F^{\ov a\un b\un c}+\tfrac{1}{2}D^{\un d}D^{\un c}F^{\ov a\un a\un b}\}+G_{\un c\ov e}{}^{\un a\ov d\ov a}\{-8D^{\ov e}D^{\un b}F^{\un c\ov b\ov c}+4D^{\ov e}D^{\un c}F^{\un b\ov b\ov c}-16D^{\un b}D^{\ov e}F^{\un c\ov b\ov c}+8D^{\un c}D^{\ov e}F^{\un b\ov b\ov c}\}+G^{\un b\ov d}{}_{\un c}{}^{\ov a}{}_{\un d}\{4D^{\un a}D^{\un c}F^{\un d\ov b\ov c}-2D^{\un a}D^{\un d}F^{\un c\ov b\ov c}-10D^{\un d}D^{\un a}F^{\un c\ov b\ov c}+2D^{\un d}D^{\un c}F^{\un a\ov b\ov c}\}+F^{\ov a\un a}{}_{\un c}\{2D^{\ov b}F_{\ov e}{}^{\un b}{}_{\un d}D^{\un d}D^{\ov e}F^{\un c\ov c\ov d}+\tfrac{1}{2}D_{\un d}F^{\ov b\un b\un d}D_{\un e}D^{\un e}F^{\un c\ov c\ov d}+\tfrac{1}{2}D_{\ov e}F^{\ov b\un b}{}_{\un d}D^{\ov e}D^{\un d}F^{\un c\ov c\ov d}\}+F^{\un a\ov b}{}_{\ov e}\{2D^{\ov e}F_{\ov f}{}^{\un b}{}_{\un c}D^{\ov a}D^{\ov f}F^{\un c\ov c\ov d}+D_{\un c}F^{\ov a\un b\un c}D_{\un d}D^{\ov e}F^{\un d\ov c\ov d}+3D_{\ov f}F^{\ov a\un b}{}_{\un c}D^{\ov f}D^{\ov e}F^{\un c\ov c\ov d}\}+F^{\un a}{}_{\un c\un d}\{4D^{\ov b}F_{\ov e}{}^{\un b\un d}D^{\ov a}D^{\ov e}F^{\un c\ov c\ov d}+D_{\un e}F^{\ov a\un b\un e}D^{\un c}D^{\ov b}F^{\un d\ov c\ov d}+6D_{\ov e}F^{\ov a\un b\un c}D^{\ov e}D^{\ov b}F^{\un d\ov c\ov d}\}+F_{\ov e\un c\un d}\{D^{\ov e}F^{\ov b\un b\un c}\big[-\tfrac{7}{2}D^{\un a}D^{\ov a}F^{\un d\ov c\ov d}+\tfrac{3}{4}D^{\un d}D^{\ov a}F^{\un a\ov c\ov d}\big]-2D^{\ov a}F^{\ov e\un b\un d}D^{\un a}D^{\ov b}F^{\un c\ov c\ov d}\}+D^{\ov a}D^{\un b}F_{\un c}{}^{\ov c}{}_{\ov e}\{-2G^{\ov b\ov d\un a\ov e\un c}+4\tilde G^{\ov d\ov e\un c\ov b\un a}+4G^{\un a\ov b\un c\ov d\ov e}\}+D^{\un a}D_{\ov e}F_{\un c}{}^{\ov c\ov d}\{-\tfrac{3}{8}G^{\un c\ov b\ov a\ov e\un b}-3G^{\un c\ov a\un b\ov b\ov e}+\tfrac{3}{4}G^{\un c\ov e\un b\ov b\ov a}\}+D^{\un b}D^{\ov b}F_{\un c}{}^{\ov d}{}_{\ov e}\{8G^{\ov a\ov e\un a\ov c\un c}-8\tilde G^{\ov e\ov c\un c\ov a\un a}-8G^{\un a\ov a\un c\ov e\ov c}\}+D_{\ov e}D^{\un a}F_{\un c}{}^{\ov b\ov c}\{-7G^{\ov e\ov d\un b\ov a\un c}-4\tilde G^{\ov d\ov a\un b\ov e\un c}+4G^{\un b\ov e\un c\ov d\ov a}\}+D_{\ov e}D_{\un c}F^{\un a\ov b\ov c}\{\tfrac{5}{2}G^{\ov e\ov d\un b\ov a\un c}+2\tilde G^{\ov d\ov a\un b\ov e\un c}-2G^{\un b\ov e\un c\ov d\ov a}\}+G^{\ov b\ov d\ov c}{}_{\ov e\un c}\{\tfrac{3}{2}D^{\ov e}D^{\un a}F^{\ov a\un b\un c}+\tfrac{3}{4}D^{\ov e}D^{\un c}F^{\ov a\un a\un b}+2D^{\un a}D^{\ov e}F^{\ov a\un b\un c}\}+F_{\un c\ov e\ov f}\{2D^{\ov a}F^{\ov c\un b\un c}D^{\ov b}D^{\ov d}F^{\un a\ov e\ov f}+2D^{\ov b}F^{\ov d\un a\un c}D^{\ov a}D^{\ov c}F^{\un b\ov e\ov f}\}+D^{\ov a}D_{\un c}F^{\un b\ov c}{}_{\ov e}\{-2\tilde G^{\ov d\ov e\un c\ov b\un a}-2G^{\un a\ov b\un c\ov d\ov e}\}+D^{\ov b}D^{\un b}F_{\un c}{}^{\ov c}{}_{\ov e}\{4G^{\un c\ov d\ov e\ov a\un a}+4G^{\un c\ov a\un a\ov d\ov e}\}+D^{\ov b}D_{\un c}F^{\un b\ov c}{}_{\ov e}\{-2G^{\un c\ov d\ov e\ov a\un a}-2G^{\un c\ov a\un a\ov d\ov e}\}+D^{\un b}D^{\ov a}F_{\un c}{}^{\ov c}{}_{\ov e}\{-5G^{\un c\ov d\ov e\ov b\un a}-5G^{\un c\ov b\un a\ov d\ov e}\}+D_{\un c}D^{\ov a}F^{\un c\ov c}{}_{\ov e}\{G^{\un b\ov d\ov e\ov b\un a}+G^{\un b\ov b\un a\ov d\ov e}\}+D_{\un c}D^{\ov b}F^{\un a\ov d}{}_{\ov e}\{5G^{\un b\ov a\un c\ov e\ov c}-2G^{\un c\ov a\un b\ov e\ov c}\}+D_{\un c}D^{\un a}F_{\un d}{}^{\ov c\ov d}\{-\tfrac{1}{2}G^{\un c\ov b\ov a\un d\un b}+\tfrac{1}{2}G^{\un d\ov b\ov a\un c\un b}\}+D_{\un c}D_{\ov e}F^{\un a\ov a\ov d}\{8G^{\un b\ov b\ov c\ov e\un c}+4G^{\un b\ov e\un c\ov b\ov c}\}+D_{\un c}D_{\ov e}F^{\un a\ov c\ov d}\{2G^{\un c\ov a\un b\ov b\ov e}-\tfrac{5}{8}G^{\un c\ov e\un b\ov b\ov a}\}+D_{\un c}D_{\ov e}F^{\un b\ov a\ov d}\{8\tilde G^{\ov b\ov c\un a\ov e\un c}+6\tilde G^{\ov b\ov c\un c\ov e\un a}\}+D_{\un c}D_{\ov e}F^{\un c\ov c\ov d}\{\tfrac{3}{8}G^{\un a\ov b\ov a\ov e\un b}+\tfrac{1}{4}G^{\un a\ov e\un b\ov b\ov a}\}+D_{\ov e}D_{\un c}F^{\un a\ov c\ov d}\{-\tfrac{3}{4}G^{\ov e\ov b\un b\ov a\un c}+\tfrac{3}{8}G^{\ov e\ov b\un c\ov a\un b}\}+D_{\ov e}D_{\un c}F^{\un b\ov b\ov c}\{6G^{\ov e\ov d\un a\ov a\un c}-4\tilde G^{\ov d\ov a\un c\ov e\un a}\}+D_{\ov e}D_{\ov f}F^{\un a\ov b\ov c}\{G^{\ov e\ov d\ov a\ov f\un b}+\tfrac{3}{2}G^{\ov f\ov d\ov a\ov e\un b}\}+G^{\ov b}{}_{\ov e}{}^{\un a\ov c}{}_{\un c}\{-4D^{\ov a}D^{\un b}F^{\un c\ov d\ov e}+2D^{\ov a}D^{\un c}F^{\un b\ov d\ov e}\}+\tilde G^{\ov b\un b}{}_{\un c\un d}\{\tfrac{1}{2}D^{\un c}D^{\un a}D^{\ov a}F^{\un d\ov c\ov d}-\tfrac{1}{4}D^{\un c}D^{\un d}D^{\ov a}F^{\un a\ov c\ov d}\}+G^{\un a\ov b\ov c}{}_{\ov e\un c}\{-10D^{\ov e}D^{\un b}F^{\un c\ov a\ov d}+5D^{\ov e}D^{\un c}F^{\un b\ov a\ov d}\}+G^{\un a\ov d\ov c}{}_{\ov e\un c}\{-\tfrac{3}{4}D^{\ov e}D^{\un b}F^{\un c\ov a\ov b}+\tfrac{3}{8}D^{\ov e}D^{\un c}F^{\un b\ov a\ov b}\}+G^{\un a\ov b\ov c}{}_{\un c\un d}\{2D^{\un c}D^{\un b}F^{\un d\ov a\ov d}-D^{\un c}D^{\un d}F^{\un b\ov a\ov d}\}+G^{\un a\ov d\ov c}{}_{\un c\un d}\{\tfrac{1}{4}D^{\un c}D^{\un b}F^{\un d\ov a\ov b}-\tfrac{1}{8}D^{\un c}D^{\un d}F^{\un b\ov a\ov b}\}+G_{\un c}{}^{\ov d\ov a\un a}{}_{\un d}\{5D^{\un d}D^{\un b}F^{\un c\ov b\ov c}-\tfrac{5}{2}D^{\un d}D^{\un c}F^{\un b\ov b\ov c}\}+G_{\un c}{}^{\ov d\ov a}{}_{\un d}{}^{\un b}\{8D^{\un c}D^{\un a}F^{\un d\ov b\ov c}-3D^{\un c}D^{\un d}F^{\un a\ov b\ov c}\}-2F^{\ov b\un a}{}_{\un c}D_{\ov e}F^{\ov a\un b}{}_{\un d}D^{\un d}D^{\ov e}F^{\un c\ov c\ov d}+4F^{\un a}{}_{\ov e\ov f}D^{\ov b}F^{\ov f\un b}{}_{\un c}D^{\ov a}D^{\ov e}F^{\un c\ov c\ov d}-2D^{\ov a}D^{\ov c}F^{\un b}{}_{\ov e\ov f}G^{\ov d\ov f\ov e\ov b\un a}+4D^{\ov a}D_{\ov e}F^{\un b\ov d}{}_{\ov f}G^{\ov e\ov f\ov c\ov b\un a}+8D^{\un a}D^{\ov a}F_{\un c}{}^{\ov c}{}_{\ov e}G^{\un b\ov b\un c\ov d\ov e}+5D^{\un a}D^{\ov b}F_{\un c}{}^{\ov d}{}_{\ov e}G^{\un c\ov a\un b\ov e\ov c}-16D^{\un a}D_{\ov e}F_{\un c}{}^{\ov a\ov d}\tilde G^{\ov b\ov c\un c\ov e\un b}+8D^{\un a}D_{\ov e}F_{\un c}{}^{\ov b\ov c}G^{\un b\ov e\un c\ov d\ov a}+4D^{\un b}D^{\ov a}F_{\un c}{}^{\ov d}{}_{\ov e}G^{\ov b\ov c\un a\ov e\un c}-2D^{\un b}D_{\ov e}F_{\un c}{}^{\ov a\ov b}G^{\ov e\ov d\un c\ov c\un a}-D_{\un c}D^{\ov b}F^{\un c\ov d}{}_{\ov e}G^{\un a\ov a\un b\ov e\ov c}+\tfrac{3}{8}D_{\un c}D^{\un c}F^{\un a\ov c\ov d}G^{\ov b\ov a\un b}-2D_{\un c}D_{\ov e}F^{\ov b\un a\un b}G^{\ov a\ov d\ov c\ov e\un c}-D_{\un c}D_{\ov e}F^{\un b\ov b\ov c}G^{\un c\ov d\ov a\ov e\un a}+6D_{\ov e}D^{\ov a}F^{\un b\ov c}{}_{\ov f}G^{\ov e\ov d\ov f\ov b\un a}+8D_{\ov e}D^{\un b}F_{\un c}{}^{\ov b\ov c}\tilde G^{\ov d\ov a\un c\ov e\un a}-D_{\un c}D_{\un d}D^{\ov b}F^{\un a\ov c\ov d}G^{\ov a\un c\un b\un d}\big)+F_{\ov c\un b\un c}\big(D_{\un d}D^{\un a}F^{\un b\ov a}{}_{\ov d}\{-6\tilde G^{\ov b\ov d\un d\ov c\un c}-4G^{\un c\ov b\ov d\ov c\un d}+4G^{\un d\ov b\ov d\ov c\un c}-4G^{\un c\ov c\un d\ov b\ov d}+4G^{\un d\ov c\un c\ov b\ov d}\}+D_{\un d}D^{\un b}F^{\un a\ov a}{}_{\ov d}\{2\tilde G^{\ov b\ov d\un d\ov c\un c}+G^{\un c\ov b\ov d\ov c\un d}-G^{\un d\ov b\ov d\ov c\un c}+G^{\un c\ov c\un d\ov b\ov d}-G^{\un d\ov c\un c\ov b\ov d}\}+G_{\un d}{}^{\ov b}{}_{\un e}{}^{\ov a\un b}\{2D^{\un d}D^{\un c}F^{\ov c\un a\un e}-D^{\un d}D^{\un e}F^{\ov c\un a\un c}-2D^{\un e}D^{\un c}F^{\ov c\un a\un d}+D^{\un e}D^{\un d}F^{\ov c\un a\un c}\}+D_{\ov d}F_{\ov e}{}^{\un a\un c}\{3F^{\ov c\un b}{}_{\un d}D^{\ov d}D^{\ov e}F^{\un d\ov a\ov b}+3F^{\ov d\un b}{}_{\un d}D^{\ov c}D^{\ov e}F^{\un d\ov a\ov b}+\tfrac{3}{2}F^{\ov e\un b}{}_{\un d}D^{\ov c}D^{\ov d}F^{\un d\ov a\ov b}\}+D^{\ov c}D^{\ov b}F^{\un b}{}_{\ov d\ov e}\{\tfrac{3}{4}G^{\un c\ov e\ov d\ov a\un a}-\tfrac{7}{2}G^{\un a\ov a\un c\ov e\ov d}+\tfrac{3}{4}G^{\un c\ov a\un a\ov e\ov d}\}+G^{\ov c\ov b\un b}{}_{\ov d\un d}\{\tfrac{3}{4}D^{\un c}D^{\un a}F^{\un d\ov a\ov d}-11D^{\un d}D^{\un a}F^{\un c\ov a\ov d}+\tfrac{7}{2}D^{\un d}D^{\un c}F^{\un a\ov a\ov d}\}+G_{\ov d}{}^{\ov b}{}_{\un d}{}^{\ov a\un b}\{-2D^{\ov d}D^{\un c}F^{\ov c\un a\un d}+D^{\ov d}D^{\un d}F^{\ov c\un a\un c}-2D^{\un a}D^{\un d}F^{\un c\ov c\ov d}\}+G^{\ov a\un b}{}_{\ov d\un d}\{2D^{\un a}D^{\ov c}D^{\un c}F^{\un d\ov b\ov d}-4D^{\un a}D^{\ov c}D^{\un d}F^{\un c\ov b\ov d}+2D^{\un c}D^{\un d}D^{\ov c}F^{\un a\ov b\ov d}\}+G^{\un c\ov b\un b\ov a}{}_{\un d}\{D_{\un e}D^{\ov c}F^{\un a\un d\un e}-2D_{\un e}D^{\un d}F^{\ov c\un a\un e}+D_{\un e}D^{\un e}F^{\ov c\un a\un d}\}+D^{\ov a}D^{\ov c}F^{\un c}{}_{\ov d\ov e}\{4G^{\ov b\ov e\un a\ov d\un b}-2\tilde G^{\ov e\ov d\un b\ov b\un a}\}+D^{\ov c}D_{\ov d}F^{\un b\ov b}{}_{\ov e}\{-10G^{\un a\ov e\ov a\ov d\un c}+\tfrac{3}{2}G^{\un c\ov d\un a\ov e\ov a}\}+D^{\ov c}D_{\ov d}F_{\ov e}{}^{\un a\un b}\{-\tfrac{3}{2}G^{\ov d\ov b\ov a\ov e\un c}-\tfrac{3}{2}G^{\ov e\ov b\ov a\ov d\un c}\}+D^{\un a}D^{\ov c}F_{\un d}{}^{\ov b}{}_{\ov d}\{-4G^{\un c\ov d\un b\ov a\un d}-14G^{\un c\ov d\un d\ov a\un b}\}+D^{\un a}D_{\un d}F^{\un b\ov b}{}_{\ov d}\{2G^{\ov c\ov d\un c\ov a\un d}-2\tilde G^{\ov d\ov a\un d\ov c\un c}\}+D^{\un a}D_{\ov d}F^{\un c\ov b}{}_{\ov e}\{11G^{\ov c\ov e\ov a\ov d\un b}+12G^{\ov d\ov e\ov a\ov c\un b}\}+D^{\un c}D^{\ov c}F^{\un a\ov a}{}_{\ov d}\{-G^{\ov b\ov d\un b}-G^{\ov d\ov b\un b}\}+D^{\un c}D^{\ov c}F_{\un d}{}^{\ov a\ov b}\{-G^{\un a\un d\un b}+\tfrac{1}{4}G^{\un d\un a\un b}\}+D^{\un c}D^{\ov c}F_{\un d}{}^{\ov a}{}_{\ov d}\{-12G^{\un a\ov b\un d\ov d\un b}+6G^{\un d\ov b\un a\ov d\un b}\}+D^{\un c}D^{\ov c}F_{\ov d}{}^{\un a}{}_{\un d}\{G^{\un d\ov b\ov a\ov d\un b}+G^{\un d\ov d\un b\ov b\ov a}\}+D^{\un c}D_{\ov d}F^{\un a\ov b}{}_{\ov e}\{-\tfrac{3}{2}G^{\ov c\ov e\ov a\ov d\un b}-2G^{\ov d\ov e\ov a\ov c\un b}\}+D_{\un d}D^{\ov c}F_{\ov d}{}^{\un a\un c}\{-G^{\un d\ov b\ov a\ov d\un b}-G^{\un d\ov d\un b\ov b\ov a}\}+D_{\un d}D^{\ov c}F_{\ov d}{}^{\un a\un d}\{G^{\un c\ov b\ov a\ov d\un b}+G^{\un c\ov d\un b\ov b\ov a}\}+G^{\ov b}{}_{\ov d\ov e}{}^{\ov c\un b}\{6D^{\un a}D^{\ov a}F^{\un c\ov d\ov e}-D^{\un c}D^{\ov a}F^{\un a\ov d\ov e}\}+G^{\ov c\ov b}{}_{\ov d\ov e}{}^{\un c}\{-9D^{\ov e}D^{\un a}F^{\un b\ov a\ov d}+3D^{\ov e}D^{\un b}F^{\un a\ov a\ov d}\}+G_{\ov d}{}^{\ov b}{}_{\ov e}{}^{\ov c\un b}\{8D^{\ov d}D^{\un a}F^{\un c\ov a\ov e}-3D^{\ov d}D^{\un c}F^{\un a\ov a\ov e}\}+G^{\ov a}{}_{\ov d\ov e}{}^{\un c}\{-3D^{\ov c}D^{\un a}D^{\ov e}F^{\un b\ov b\ov d}+\tfrac{3}{2}D^{\ov c}D^{\un b}D^{\ov e}F^{\un a\ov b\ov d}\}+G^{\ov b}{}_{\ov d\ov e}{}^{\un c}\{3D^{\ov c}D^{\ov e}D^{\un a}F^{\un b\ov a\ov d}-\tfrac{3}{2}D^{\ov c}D^{\ov e}D^{\un b}F^{\un a\ov a\ov d}\}+G^{\ov b\ov a\un b}\{-2D_{\un d}D^{\un c}F^{\ov c\un a\un d}+D_{\un d}D^{\un d}F^{\ov c\un a\un c}\}+\tilde G^{\ov b\ov a\un b}{}_{\ov d\un d}\{2D^{\un c}D^{\ov d}F^{\ov c\un a\un d}-2D^{\un d}D^{\ov d}F^{\ov c\un a\un c}\}+G^{\ov b\un b}{}_{\ov d\un d}\{4D^{\un a}D^{\un d}D^{\ov c}F^{\un c\ov a\ov d}-2D^{\un c}D^{\ov c}D^{\un d}F^{\un a\ov a\ov d}\}+G_{\ov d\un d}{}^{\un a\un b}\{-2D^{\un c}D^{\ov c}D^{\ov d}F^{\un d\ov a\ov b}+2D^{\un d}D^{\ov c}D^{\ov d}F^{\un c\ov a\ov b}\}+G_{\ov d\un d}{}^{\un a\un c}\{\tfrac{3}{4}D^{\ov c}D^{\un b}D^{\ov d}F^{\un d\ov a\ov b}-\tfrac{3}{2}D^{\ov c}D^{\un d}D^{\ov d}F^{\un b\ov a\ov b}\}+G^{\un c\ov b\un a}{}_{\ov d\un d}\{\tfrac{3}{2}D^{\ov c}D^{\un b}F^{\un d\ov a\ov d}-3D^{\ov c}D^{\un d}F^{\un b\ov a\ov d}\}+G^{\un c\un a}{}_{\un d}\{\tfrac{3}{16}D^{\ov c}D^{\un b}F^{\un d\ov a\ov b}-\tfrac{3}{8}D^{\ov c}D^{\un d}F^{\un b\ov a\ov b}\}-F_{\ov d}{}^{\un c}{}_{\un d}D_{\ov e}F^{\ov d\un a\un b}D^{\ov e}D^{\ov c}F^{\un d\ov a\ov b}-7D^{\ov c}D_{\ov d}F^{\un b\ov a}{}_{\ov e}G^{\un a\ov d\un c\ov b\ov e}+2D^{\un a}D^{\ov c}F^{\un c\ov a}{}_{\ov d}G^{\ov d\ov b\un b}-2D^{\un a}D^{\ov c}F_{\un d}{}^{\ov a}{}_{\ov d}G^{\un c\ov b\un b\ov d\un d}+2D^{\un c}D^{\ov c}F_{\un d}{}^{\ov b}{}_{\ov d}G^{\un b\ov a\un a\ov d\un d}-2D_{\un d}D^{\ov c}F^{\un a\ov a}{}_{\ov d}G^{\un c\ov d\un b\ov b\un d}+2D_{\un d}D^{\ov c}F^{\un c\ov a}{}_{\ov d}G^{\un b\ov b\un a\ov d\un d}-\tfrac{1}{2}D_{\un d}D^{\ov c}F^{\un d\ov a\ov b}G^{\un c\un b\un a}+4D_{\un d}D^{\ov c}F^{\un d\ov a}{}_{\ov d}G^{\un c\ov b\un b\ov d\un a}+4D_{\un d}D^{\ov c}F^{\un d\ov b}{}_{\ov d}G^{\un c\ov d\un b\ov a\un a}+8D_{\ov d}D^{\ov c}F^{\un c\ov b}{}_{\ov e}\tilde G^{\ov e\ov a\un b\ov d\un a}+D_{\ov d}D^{\ov c}F_{\ov e}{}^{\un a\un c}G^{\ov d\ov b\ov a\ov e\un b}+4D^{\un a}D^{\ov c}D_{\ov d}F^{\un c\ov b}{}_{\ov e}G^{\ov a\ov e\ov d\un b}\big)+F_{\un b\un c\un d}\big(D^{\un c}D^{\ov b}F^{\un d}{}_{\ov c\ov d}\{-G^{\ov a\ov d\un a\ov c\un b}+\tfrac{1}{2}\tilde G^{\ov d\ov c\un b\ov a\un a}-\tfrac{1}{4}G^{\un b\ov d\ov c\ov a\un a}+\tfrac{1}{2}G^{\un a\ov a\un b\ov d\ov c}-\tfrac{1}{4}G^{\un b\ov a\un a\ov d\ov c}\}+D^{\un c}D_{\ov c}F^{\un d\ov a}{}_{\ov d}\{-\tfrac{3}{2}G^{\ov c\ov b\un a\ov d\un b}+2G^{\ov c\ov b\un b\ov d\un a}-\tilde G^{\ov b\ov d\un a\ov c\un b}+2\tilde G^{\ov b\ov d\un b\ov c\un a}+G^{\un a\ov c\un b\ov b\ov d}\}+G^{\ov a}{}_{\un e\ov c}{}^{\un b}\{-\tfrac{1}{2}D^{\un c}D^{\un d}D^{\un a}F^{\un e\ov b\ov c}+\tfrac{1}{4}D^{\un c}D^{\un d}D^{\un e}F^{\un a\ov b\ov c}+D^{\un c}D^{\un e}D^{\un a}F^{\un d\ov b\ov c}-\tfrac{1}{2}D^{\un c}D^{\un e}D^{\un d}F^{\un a\ov b\ov c}\}+D^{\un a}D_{\ov c}F^{\un b\ov b}{}_{\ov d}\{20G^{\ov c\ov d\un c\ov a\un d}-16\tilde G^{\ov d\ov a\un d\ov c\un c}-G^{\un c\ov c\un d\ov d\ov a}\}+D^{\un b}D_{\ov c}F^{\un a\ov b}{}_{\ov d}\{-\tfrac{25}{2}G^{\ov c\ov d\un c\ov a\un d}+8\tilde G^{\ov d\ov a\un d\ov c\un c}+\tfrac{1}{2}G^{\un c\ov c\un d\ov d\ov a}\}+D^{\un c}D^{\un d}F_{\ov c}{}^{\un a}{}_{\un e}\{\tfrac{1}{2}G^{\ov c\ov b\un b\ov a\un e}+\tfrac{1}{4}\tilde G^{\ov b\ov a\un b\ov c\un e}-\tfrac{1}{4}\tilde G^{\ov b\ov a\un e\ov c\un b}\}+D^{\un c}D_{\un e}F_{\ov c}{}^{\un a\un d}\{-G^{\ov c\ov b\un b\ov a\un e}-\tfrac{1}{2}\tilde G^{\ov b\ov a\un b\ov c\un e}+\tfrac{1}{2}\tilde G^{\ov b\ov a\un e\ov c\un b}\}+G^{\ov b\un b}{}_{\ov c\un e}\{-\tfrac{1}{4}D^{\un c}D^{\un d}D^{\un a}F^{\un e\ov a\ov c}+D^{\un c}D^{\un e}D^{\un a}F^{\un d\ov a\ov c}-\tfrac{1}{2}D^{\un c}D^{\un e}D^{\un d}F^{\un a\ov a\ov c}\}+G^{\un c\ov b\un d}{}_{\ov c\un e}\{-\tfrac{1}{4}D^{\un b}D^{\un a}F^{\un e\ov a\ov c}+D^{\un e}D^{\un a}F^{\un b\ov a\ov c}-\tfrac{1}{2}D^{\un e}D^{\un b}F^{\un a\ov a\ov c}\}+D^{\un c}D^{\un d}F_{\un e}{}^{\ov b}{}_{\ov c}\{\tfrac{1}{2}G^{\un a\ov a\un e\ov c\un b}-\tfrac{1}{4}G^{\un e\ov a\un a\ov c\un b}\}+D^{\un c}D_{\un e}F^{\un d\ov b}{}_{\ov c}\{-G^{\un a\ov a\un e\ov c\un b}+\tfrac{1}{2}G^{\un e\ov a\un a\ov c\un b}\}+D^{\un c}D_{\ov c}F^{\un d\ov b}{}_{\ov d}\{2G^{\ov c\ov d\un b\ov a\un a}-\tfrac{1}{2}G^{\un b\ov c\un a\ov d\ov a}\}+D_{\ov c}D^{\un a}F^{\un b\ov a}{}_{\ov d}\{-8\tilde G^{\ov b\ov d\un d\ov c\un c}-G^{\un c\ov c\un d\ov b\ov d}\}+D_{\ov c}D^{\un b}F^{\un a\ov a}{}_{\ov d}\{4\tilde G^{\ov b\ov d\un d\ov c\un c}+\tfrac{1}{2}G^{\un c\ov c\un d\ov b\ov d}\}+G_{\ov c}{}^{\ov b\un d}\{2D^{\un b}D^{\un a}F^{\un c\ov a\ov c}-D^{\un b}D^{\un c}F^{\un a\ov a\ov c}\}+G_{\ov c}{}^{\ov b\un c}{}_{\ov d}{}^{\un d}\{24D^{\un a}D^{\ov c}F^{\un b\ov a\ov d}-\tfrac{23}{2}D^{\un b}D^{\ov c}F^{\un a\ov a\ov d}\}+G_{\ov c\ov d}{}^{\un b\ov b\un d}\{14D^{\ov c}D^{\un a}F^{\un c\ov a\ov d}-7D^{\ov c}D^{\un c}F^{\un a\ov a\ov d}\}+G_{\ov c}{}^{\un b\un a}{}_{\un e}\{\tfrac{1}{4}D^{\un c}D^{\un d}D^{\ov c}F^{\un e\ov a\ov b}-\tfrac{1}{2}D^{\un c}D^{\un e}D^{\ov c}F^{\un d\ov a\ov b}\}+G^{\un c\ov b\un d}{}_{\ov c\ov d}\{-\tfrac{1}{2}D^{\un a}D^{\ov a}F^{\un b\ov c\ov d}+\tfrac{1}{4}D^{\un b}D^{\ov a}F^{\un a\ov c\ov d}\}+G^{\un b\ov b\un a}{}_{\ov c\un e}\{-\tfrac{1}{2}D^{\un c}D^{\un d}F^{\un e\ov a\ov c}+D^{\un c}D^{\un e}F^{\un d\ov a\ov c}\}+G^{\un c\ov a}{}_{\un e\ov c}{}^{\un b}\{5D^{\un e}D^{\un a}F^{\un d\ov b\ov c}-\tfrac{3}{2}D^{\un e}D^{\un d}F^{\un a\ov b\ov c}\}+G^{\un d\ov b}{}_{\un e\ov c}{}^{\un b}\{-D^{\un c}D^{\un a}F^{\un e\ov a\ov c}+\tfrac{1}{2}D^{\un c}D^{\un e}F^{\un a\ov a\ov c}\}+G^{\un b\un a}{}_{\un e}\{-\tfrac{1}{16}D^{\un c}D^{\un d}F^{\un e\ov a\ov b}+\tfrac{1}{8}D^{\un c}D^{\un e}F^{\un d\ov a\ov b}\}-\tfrac{1}{2}D^{\un c}D_{\ov c}F^{\un a\un d}{}_{\un e}G^{\ov c\ov b\un b\ov a\un e}-\tfrac{1}{4}D^{\un c}D_{\ov c}F^{\un d\ov a\ov b}G^{\ov c\un b\un a}\big)+D_{\ov c}F_{\un b\ov d\ov e}\big(G^{\ov b\ov d\ov c}{}_{\un c}\{3D^{\un b}D^{\un a}F^{\un c\ov a\ov e}-\tfrac{7}{2}D^{\un b}D^{\un c}F^{\un a\ov a\ov e}-\tfrac{19}{4}D^{\un c}D^{\un a}F^{\un b\ov a\ov e}-\tfrac{19}{4}D^{\un c}D^{\un b}F^{\un a\ov a\ov e}\}+D^{\ov c}F^{\ov e\un a}{}_{\un c}\{3\tilde G^{\ov b\ov a\un c\ov d\un b}+\tfrac{7}{2}G^{\un b\ov b\ov a\ov d\un c}+\tfrac{7}{2}G^{\un b\ov d\un c\ov b\ov a}\}+D^{\ov c}D^{\ov b}F_{\un c}{}^{\ov d\ov e}\{-3G^{\ov a\un a\un b\un c}-6G^{\ov a\un c\un a\un b}-6\tilde G^{\ov a\un b\un a\un c}\}+D^{\ov c}F^{\ov d\un a}{}_{\un c}\{\tfrac{7}{2}G^{\un c\ov b\ov a\ov e\un b}+\tfrac{7}{2}G^{\un c\ov e\un b\ov b\ov a}\}+D_{\ov f}F^{\un a\ov d\ov e}\{\tfrac{5}{8}G^{\ov c\ov b\ov a\ov f\un b}-\tfrac{1}{4}G^{\ov f\ov b\ov a\ov c\un b}\}+D_{\un c}D^{\ov b}F^{\un a\ov d\ov e}\{4G^{\ov a\un b\ov c\un c}-2G^{\ov a\un c\ov c\un b}\}+G^{\ov b\ov e\ov d\ov c}{}_{\un c}\{\tfrac{11}{2}D^{\un a}F^{\ov a\un b\un c}+\tfrac{19}{4}D^{\un c}F^{\ov a\un a\un b}\}+G^{\ov a\ov e\ov c}{}_{\un c}\{7D^{\un a}D^{\un b}F^{\un c\ov b\ov d}-\tfrac{11}{2}D^{\un a}D^{\un c}F^{\un b\ov b\ov d}\}-4D^{\ov a}F^{\ov c\un b}{}_{\un c}G^{\ov b\ov d\un a\ov e\un c}-11D^{\ov b}F^{\un a\ov e}{}_{\ov f}G^{\ov a\ov f\ov d\ov c\un b}+6D^{\ov c}F^{\ov d\un b}{}_{\un c}G^{\ov e\ov b\un a\ov a\un c}-\tfrac{3}{2}D^{\ov c}F_{\un c}{}^{\ov d\ov e}G^{\un c\ov b\ov a\un b\un a}+7D^{\ov d}F^{\un a\ov a}{}_{\ov f}G^{\ov e\ov b\ov f\ov c\un b}-6D^{\ov e}F^{\un a\ov b}{}_{\ov f}G^{\ov c\ov f\ov a\ov d\un b}+\tfrac{31}{2}D_{\ov f}F^{\un a\ov b\ov d}G^{\ov f\ov e\ov a\ov c\un b}-4D^{\ov a}D^{\ov c}F^{\un b\ov e}{}_{\ov f}G^{\ov d\ov f\ov b\un a}+2D^{\ov a}D^{\ov c}F_{\un c}{}^{\ov d\ov e}G^{\ov b\un a\un b\un c}+2D^{\ov a}D_{\ov f}F^{\un b\ov d\ov e}G^{\ov c\ov f\ov b\un a}+6D^{\ov c}D^{\ov d}F^{\un b\ov a}{}_{\ov f}G^{\ov b\ov f\ov e\un a}+6D^{\ov c}D^{\ov d}F_{\un c}{}^{\ov a\ov b}\tilde G^{\ov e\un a\un b\un c}+6D^{\ov c}D^{\ov e}F^{\un a\ov b}{}_{\ov f}G^{\ov a\ov f\ov d\un b}-3D^{\ov c}D^{\ov e}F_{\un c}{}^{\ov a\ov b}G^{\ov d\un b\un a\un c}-8D^{\un a}D^{\ov b}F_{\un c}{}^{\ov d\ov e}G^{\ov a\un b\ov c\un c}-10D^{\un a}D^{\ov c}F_{\un c}{}^{\ov b\ov d}G^{\ov a\un c\ov e\un b}-4D^{\un b}D^{\ov b}F_{\un c}{}^{\ov d\ov e}G^{\ov a\un a\ov c\un c}-2D^{\un b}D^{\ov c}F_{\un c}{}^{\ov a\ov b}G^{\ov d\un a\ov e\un c}+12D^{\un b}D^{\ov c}F_{\un c}{}^{\ov a\ov e}G^{\ov b\un a\ov d\un c}-2D_{\un c}D^{\ov a}F^{\un b\ov d\ov e}G^{\ov b\un a\ov c\un c}+2D_{\ov f}D^{\ov a}F^{\un a\ov d\ov e}G^{\ov c\ov f\ov b\un b}-\tfrac{7}{16}D_{\ov f}D^{\ov c}F^{\un a\ov d\ov e}G^{\ov a\ov b\ov f\un b}-4D_{\ov f}D^{\ov e}F^{\un b\ov a\ov b}G^{\ov c\ov f\ov d\un a}\big)+F^{\un a}{}_{\un b\un c}\big(G_{\un d\ov c\un e}{}^{\ov a\un c}\{-2D^{\un d}D^{\un b}F^{\un e\ov b\ov c}+2D^{\un d}D^{\un e}F^{\un b\ov b\ov c}+2D^{\un e}D^{\un b}F^{\un d\ov b\ov c}-2D^{\un e}D^{\un d}F^{\un b\ov b\ov c}\}+D^{\un b}D_{\ov c}F_{\un d}{}^{\ov b}{}_{\ov d}\{G^{\un c\ov d\ov a\ov c\un d}+G^{\un c\ov c\un d\ov d\ov a}-3G^{\un d\ov c\un c\ov d\ov a}\}+D_{\un d}D_{\ov c}F^{\un c\ov b}{}_{\ov d}\{-4G^{\ov c\ov d\un b\ov a\un d}+4\tilde G^{\ov d\ov a\un d\ov c\un b}-6G^{\un d\ov c\un b\ov d\ov a}\}+D^{\un b}D^{\ov a}F_{\un d\ov c\ov d}\{-\tfrac{1}{2}G^{\un c\ov b\un d\ov d\ov c}+\tfrac{3}{2}G^{\un d\ov b\un c\ov d\ov c}\}+D_{\un d}D^{\ov b}F^{\un c}{}_{\ov c\ov d}\{\tfrac{3}{2}G^{\un b\ov a\un d\ov d\ov c}-2G^{\un d\ov a\un b\ov d\ov c}\}+D_{\un d}D_{\ov c}F^{\un c\ov a}{}_{\ov d}\{5G^{\un b\ov b\ov d\ov c\un d}+5G^{\un b\ov c\un d\ov b\ov d}\}+G^{\ov b}{}_{\ov c\un d}\{D^{\un b}D^{\un c}F^{\un d\ov a\ov c}-4D^{\un b}D^{\un d}F^{\un c\ov a\ov c}\}+G_{\ov c}{}^{\ov a\un c}\{2D_{\un d}D^{\un b}F^{\un d\ov b\ov c}-2D_{\un d}D^{\un d}F^{\un b\ov b\ov c}\}+G_{\ov c}{}^{\ov b\un b}{}_{\ov d\un d}\{7D^{\ov c}D^{\un c}F^{\un d\ov a\ov d}-16D^{\ov c}D^{\un d}F^{\un c\ov a\ov d}\}+G_{\ov c\ov d}{}^{\un b\ov a}{}_{\un d}\{-2D^{\ov c}D^{\un d}F^{\un c\ov b\ov d}-D^{\un c}D^{\ov c}F^{\un d\ov b\ov d}\}+G_{\ov c\ov d\un d}{}^{\ov a\un c}\{2D^{\ov c}D^{\un b}F^{\un d\ov b\ov d}-2D^{\ov c}D^{\un d}F^{\un b\ov b\ov d}\}+\tilde G^{\ov b}{}_{\ov c}{}^{\un c}{}_{\ov d\un d}\{-12D^{\un b}D^{\ov d}F^{\un d\ov a\ov c}+24D^{\un d}D^{\ov d}F^{\un b\ov a\ov c}\}+G_{\ov c}{}^{\un c}{}_{\un d}\{-\tfrac{1}{4}D^{\ov c}D^{\un b}F^{\un d\ov a\ov b}+\tfrac{1}{2}D^{\ov c}D^{\un d}F^{\un b\ov a\ov b}\}+G_{\ov c\un d}{}^{\un c}\{-D^{\un b}D^{\ov c}F^{\un d\ov a\ov b}+D^{\un d}D^{\ov c}F^{\un b\ov a\ov b}\}+G^{\un b\ov a\un c}{}_{\ov c\un d}\{-4D_{\un e}D^{\un d}F^{\un e\ov b\ov c}+2D_{\un e}D^{\un e}F^{\un d\ov b\ov c}\}+G^{\un b\un c}{}_{\un d}\{\tfrac{1}{2}D_{\un e}D^{\un d}F^{\un e\ov a\ov b}-\tfrac{1}{4}D_{\un e}D^{\un e}F^{\un d\ov a\ov b}\}-2D^{\un b}D_{\un d}F^{\un c\ov b}{}_{\ov c}G^{\ov c\ov a\un d}+D_{\un d}D^{\ov a}F^{\un d}{}_{\ov c\ov d}G^{\un b\ov b\un c\ov d\ov c}-2D_{\un d}D_{\un e}F^{\un c\ov b}{}_{\ov c}G^{\un b\ov c\un d\ov a\un e}-2D_{\un d}D_{\ov c}F^{\un d\ov b}{}_{\ov d}G^{\un b\ov c\un c\ov d\ov a}\big)+F^{\un a\ov b}{}_{\ov c}\big(D_{\un b}D_{\un c}F_{\un d}{}^{\ov a}{}_{\ov d}\{\tfrac{3}{2}G^{\un b\ov c\un c\ov d\un d}-4G^{\un b\ov c\un d\ov d\un c}-G^{\un b\ov d\un c\ov c\un d}+2G^{\un b\ov d\un d\ov c\un c}-\tfrac{3}{2}G^{\un c\ov c\un b\ov d\un d}+G^{\un c\ov d\un b\ov c\un d}+4G^{\un d\ov c\un b\ov d\un c}-2G^{\un d\ov d\un b\ov c\un c}\}+D_{\un b}D_{\ov d}F_{\un c}{}^{\ov c}{}_{\ov e}\{-6G^{\ov d\ov a\un b\ov e\un c}-8G^{\ov d\ov e\un c\ov a\un b}-4G^{\un b\ov e\ov a\ov d\un c}+4G^{\un c\ov e\ov a\ov d\un b}-4G^{\un b\ov d\un c\ov e\ov a}+4G^{\un c\ov d\un b\ov e\ov a}\}+D_{\ov d}D_{\un b}F_{\un c}{}^{\ov a}{}_{\ov e}\{-\tfrac{7}{2}G^{\ov d\ov c\un b\ov e\un c}+8G^{\ov d\ov c\un c\ov e\un b}+G^{\ov d\ov e\un b\ov c\un c}-2G^{\ov d\ov e\un c\ov c\un b}\}+D_{\un b}D^{\ov c}F_{\un c\ov d\ov e}\{-G^{\un b\ov a\un c\ov e\ov d}+G^{\un c\ov a\un b\ov e\ov d}\}+D_{\un b}D^{\un b}F_{\un c}{}^{\ov a}{}_{\ov d}\{-\tfrac{3}{2}G^{\ov c\ov d\un c}+G^{\ov d\ov c\un c}\}+D_{\un b}D_{\un c}F^{\un b\ov a}{}_{\ov d}\{4G^{\ov c\ov d\un c}-2G^{\ov d\ov c\un c}\}+D_{\un b}D_{\ov d}F_{\un c}{}^{\ov a}{}_{\ov e}\{-8\tilde G^{\ov c\ov e\un b\ov d\un c}+12\tilde G^{\ov c\ov e\un c\ov d\un b}\}+D_{\ov d}D_{\ov e}F_{\un b}{}^{\ov c}{}_{\ov f}\{8G^{\ov d\ov f\ov a\ov e\un b}+10G^{\ov e\ov f\ov a\ov d\un b}\}+\tfrac{7}{2}D_{\ov d}D^{\ov c}F_{\un b\ov e\ov f}G^{\ov a\ov f\ov e\ov d\un b}\big)+F^{\un a}{}_{\ov c\ov d}\big(D_{\un b}D_{\ov e}F_{\un c}{}^{\ov b\ov c}\{4G^{\un b\ov d\ov a\ov e\un c}-4G^{\un c\ov d\ov a\ov e\un b}+4G^{\un b\ov e\un c\ov d\ov a}-4G^{\un c\ov e\un b\ov d\ov a}\}+D_{\un b}D_{\ov e}F_{\un c}{}^{\ov c\ov d}\{\tfrac{1}{2}G^{\un b\ov b\ov a\ov e\un c}-\tfrac{1}{2}G^{\un c\ov b\ov a\ov e\un b}+\tfrac{1}{2}G^{\un b\ov e\un c\ov b\ov a}-\tfrac{1}{2}G^{\un c\ov e\un b\ov b\ov a}\}+D_{\un b}D^{\ov a}F_{\un c}{}^{\ov c}{}_{\ov e}\{4G^{\un b\ov b\un c\ov d\ov e}-4G^{\un c\ov b\un b\ov d\ov e}\}+D_{\un b}D_{\un c}F_{\un d}{}^{\ov c\ov d}\{-G^{\un b\ov b\un d\ov a\un c}+G^{\un d\ov b\un b\ov a\un c}\}+D_{\un b}D_{\ov e}F_{\un c}{}^{\ov a\ov b}\{-\tilde G^{\ov d\ov c\un b\ov e\un c}+\tilde G^{\ov d\ov c\un c\ov e\un b}\}+D_{\un b}D_{\ov e}F_{\un c}{}^{\ov a\ov d}\{8\tilde G^{\ov b\ov c\un b\ov e\un c}-12\tilde G^{\ov b\ov c\un c\ov e\un b}\}+D_{\ov e}D_{\ov f}F_{\un b}{}^{\ov b\ov c}\{-8G^{\ov e\ov d\ov a\ov f\un b}-10G^{\ov f\ov d\ov a\ov e\un b}\}+D_{\ov e}D_{\ov f}F_{\un b}{}^{\ov c\ov d}\{-\tfrac{1}{2}G^{\ov e\ov b\ov a\ov f\un b}-\tfrac{3}{4}G^{\ov f\ov b\ov a\ov e\un b}\}+D_{\un b}D_{\un c}F^{\un b\ov c\ov d}G^{\ov b\ov a\un c}-14D_{\ov e}D^{\ov a}F_{\un b}{}^{\ov c}{}_{\ov f}G^{\ov b\ov d\ov f\ov e\un b}+D_{\ov e}D_{\un b}F_{\un c}{}^{\ov c\ov d}G^{\ov e\ov b\un c\ov a\un b}\big)+D_{\ov c}F_{\ov d}{}^{\un a}{}_{\un b}\big(D^{\ov c}D_{\ov e}F_{\un c}{}^{\ov a\ov b}\{-3G^{\ov d\un b\ov e\un c}+6G^{\ov d\un c\ov e\un b}\}+D^{\un b}D_{\ov e}F_{\un c}{}^{\ov a\ov b}\{2G^{\ov c\ov e\ov d\un c}-\tfrac{3}{2}G^{\ov d\ov e\ov c\un c}\}+D_{\un c}D^{\ov c}F_{\un d}{}^{\ov a\ov b}\{2G^{\ov d\un c\un b\un d}+\tfrac{1}{2}\tilde G^{\ov d\un d\un b\un c}\}+D_{\un c}D^{\ov d}F_{\un d}{}^{\ov a\ov b}\{2G^{\ov c\un c\un b\un d}+\tfrac{1}{2}\tilde G^{\ov c\un d\un b\un c}\}+D_{\ov e}D^{\ov d}F_{\un c}{}^{\ov a\ov b}\{-2G^{\ov c\un b\ov e\un c}+4G^{\ov c\un c\ov e\un b}\}+G^{\ov a}{}_{\ov e}{}^{\ov c}{}_{\un c}\{3D^{\un b}D^{\ov d}F^{\un c\ov b\ov e}-\tfrac{11}{2}D^{\un c}D^{\ov d}F^{\un b\ov b\ov e}\}+\tilde G^{\ov b\ov a}{}_{\un c}{}^{\ov d}{}_{\un d}\{-D^{\ov c}F^{\un b\un c\un d}-2D^{\un d}F^{\ov c\un b\un c}\}-2D_{\un c}F^{\ov d\un b}{}_{\un d}\tilde G^{\ov b\ov a\un d\ov c\un c}-\tfrac{3}{8}D^{\ov c}D^{\ov d}F_{\un c}{}^{\ov a\ov b}G^{\un b\un c}+D^{\ov c}D_{\un c}F_{\un d}{}^{\ov a\ov b}G^{\ov d\un c\un b\un d}-4D^{\un b}D^{\ov c}F^{\ov d}{}_{\un c\un d}G^{\ov a\un d\ov b\un c}-2D_{\un c}D^{\ov c}F^{\un b\ov d}{}_{\ov e}G^{\ov a\ov b\ov e\un c}+\tfrac{11}{4}D_{\un c}D_{\ov e}F^{\un b\ov a\ov b}G^{\ov d\ov e\ov c\un c}\big)+G_{\un b\un c}\big(D_{\un d}F^{\un a\un b}{}_{\un e}\{\tfrac{1}{2}D^{\un d}D^{\un c}F^{\un e\ov a\ov b}-\tfrac{1}{4}D^{\un d}D^{\un e}F^{\un c\ov a\ov b}-\tfrac{1}{2}D^{\un e}D^{\un c}F^{\un d\ov a\ov b}+\tfrac{1}{4}D^{\un e}D^{\un d}F^{\un c\ov a\ov b}\}+D_{\un d}F^{\ov b\un b\un d}\{D_{\un e}D^{\un a}F^{\ov a\un c\un e}+\tfrac{1}{2}D_{\un e}D^{\un e}F^{\ov a\un a\un c}\}+D_{\un d}F^{\un a\un b\un d}\{-\tfrac{1}{2}D_{\un e}D^{\un c}F^{\un e\ov a\ov b}+\tfrac{1}{4}D_{\un e}D^{\un e}F^{\un c\ov a\ov b}\}+D_{\ov c}F^{\ov b\un b}{}_{\un d}\{D^{\ov c}D^{\un a}F^{\ov a\un c\un d}+\tfrac{1}{2}D^{\ov c}D^{\un d}F^{\ov a\un a\un c}\}+D_{\ov c}F^{\un a\un b}{}_{\un d}\{-\tfrac{1}{2}D^{\ov c}D^{\un c}F^{\un d\ov a\ov b}+\tfrac{1}{4}D^{\ov c}D^{\un d}F^{\un c\ov a\ov b}\}-2D^{\ov a}F_{\ov c}{}^{\un c}{}_{\un d}D^{\un a}D^{\ov b}F^{\ov c\un b\un d}+2D^{\ov b}F_{\ov c}{}^{\un c}{}_{\un d}D^{\un d}D^{\ov a}F^{\ov c\un a\un b}-\tfrac{1}{4}D_{\un d}F_{\ov c}{}^{\un a\un d}D^{\un b}D^{\ov c}F^{\un c\ov a\ov b}-2D_{\ov c}F^{\ov a\un c}{}_{\un d}D^{\un d}D^{\ov c}F^{\ov b\un a\un b}+2D_{\ov c}F^{\ov b\un c}{}_{\un d}D^{\un a}D^{\ov c}F^{\ov a\un b\un d}\big)+G_{\ov c\un b\ov d\un c}\big(D_{\un d}F^{\un d\ov a\ov b}\{-\tfrac{3}{8}D^{\un c}D^{\un a}F^{\un b\ov c\ov d}+\tfrac{3}{4}D^{\un c}D^{\un b}F^{\un a\ov c\ov d}\}-2D^{\ov a}F^{\un b\un c}{}_{\un d}D^{\un a}D^{\ov b}F^{\un d\ov c\ov d}+4D^{\ov a}F_{\ov e}{}^{\un b\un c}D^{\ov b}D^{\ov e}F^{\un a\ov c\ov d}-4D^{\ov b}F^{\un a\ov d}{}_{\ov e}D^{\un c}D^{\ov a}F^{\un b\ov c\ov e}-2D^{\ov b}F^{\un b\un c}{}_{\un d}D^{\un d}D^{\ov a}F^{\un a\ov c\ov d}+4D^{\ov b}F_{\ov e}{}^{\un a\un b}D^{\ov a}D^{\ov e}F^{\un c\ov c\ov d}+4D^{\ov c}F^{\un a\ov a}{}_{\ov e}D^{\un b}D^{\ov d}F^{\un c\ov b\ov e}+8D^{\ov d}F^{\un a\ov b}{}_{\ov e}D^{\un b}D^{\ov c}F^{\un c\ov a\ov e}+D_{\un d}F^{\ov a\un b\un d}D^{\un c}D^{\ov b}F^{\un a\ov c\ov d}-D_{\un d}F^{\ov b\un b\un d}D^{\un a}D^{\ov a}F^{\un c\ov c\ov d}+D_{\un d}F^{\ov c\un a\un d}D^{\un c}D^{\ov d}F^{\un b\ov a\ov b}-\tfrac{1}{2}D_{\un d}F^{\ov d\un a\un d}D^{\un c}D^{\ov c}F^{\un b\ov a\ov b}+6D_{\ov e}F^{\ov a\un b\un c}D^{\ov e}D^{\ov b}F^{\un a\ov c\ov d}+6D_{\ov e}F^{\ov b\un a\un b}D^{\ov e}D^{\ov a}F^{\un c\ov c\ov d}+4D_{\ov e}F^{\un a\ov a\ov d}D^{\un c}D^{\ov e}F^{\un b\ov b\ov c}\big)+G^{\ov a}{}_{\un b\ov c\un c}\big(D_{\un d}F^{\un a\un b}{}_{\un e}\{-4D^{\un d}D^{\un c}F^{\un e\ov b\ov c}+2D^{\un d}D^{\un e}F^{\un c\ov b\ov c}+4D^{\un e}D^{\un c}F^{\un d\ov b\ov c}-2D^{\un e}D^{\un d}F^{\un c\ov b\ov c}\}+D_{\ov d}F^{\un a\ov b}{}_{\ov e}\{\tfrac{7}{2}D^{\ov d}D^{\un b}F^{\un c\ov c\ov e}-7D^{\ov d}D^{\un c}F^{\un b\ov c\ov e}+6D^{\un b}D^{\ov d}F^{\un c\ov c\ov e}\}+D_{\ov d}F^{\un a\un b}{}_{\un d}\{4D^{\ov d}D^{\un c}F^{\un d\ov b\ov c}-2D^{\ov d}D^{\un d}F^{\un c\ov b\ov c}-4D^{\un d}D^{\ov d}F^{\un c\ov b\ov c}\}+D_{\un d}F^{\un a\un b\un d}\{4D_{\un e}D^{\un c}F^{\un e\ov b\ov c}-2D_{\un e}D^{\un e}F^{\un c\ov b\ov c}\}-4D^{\ov b}F^{\un a}{}_{\ov d\ov e}D^{\un c}D^{\ov c}F^{\un b\ov d\ov e}-4D_{\un d}F_{\ov d}{}^{\un c\un d}D^{\un a}D^{\ov d}F^{\un b\ov b\ov c}-4D_{\ov d}F^{\un b\un c}{}_{\un d}D^{\un a}D^{\ov d}F^{\un d\ov b\ov c}\big)+D_{\un b}F_{\ov c\un c}{}^{\un b}\big(G^{\ov a}{}_{\un d}{}^{\ov b\un c}\{D_{\un e}D^{\ov c}F^{\un a\un d\un e}-2D_{\un e}D^{\un d}F^{\ov c\un a\un e}+D_{\un e}D^{\un e}F^{\ov c\un a\un d}\}-\tfrac{5}{8}D_{\un d}F^{\un d\ov a\ov b}G^{\ov c\un a\un c}-2D_{\un d}F^{\un d\ov c}{}_{\ov d}G^{\ov d\ov b\un a\ov a\un c}-2D^{\un a}D^{\ov c}F_{\un d}{}^{\ov a}{}_{\ov d}G^{\ov b\un c\ov d\un d}-2D_{\un d}D^{\ov c}F^{\un a\ov a}{}_{\ov d}G^{\ov b\un d\ov d\un c}-\tfrac{1}{2}D_{\un d}D^{\ov c}F^{\un d\ov a\ov b}G^{\un a\un c}+4D_{\un d}D^{\ov c}F^{\un d\ov a}{}_{\ov d}G^{\ov b\un c\ov d\un a}+4D_{\un d}D^{\ov c}F^{\un d\ov b}{}_{\ov d}G^{\ov a\un a\ov d\un c}-D_{\un d}D^{\ov c}F_{\ov d}{}^{\un a\un d}G^{\ov a\ov b\ov d\un c}\big)+D_{\ov c}F^{\un a}{}_{\ov d\ov e}\big(G^{\ov a\ov b}{}_{\ov f\un b}\{\tfrac{1}{4}D^{\ov c}D^{\ov f}F^{\un b\ov d\ov e}+\tfrac{13}{16}D^{\ov f}D^{\ov c}F^{\un b\ov d\ov e}\}+G^{\ov a\ov e}{}_{\ov f\un b}\{14D^{\ov c}D^{\ov f}F^{\un b\ov b\ov d}+17D^{\ov f}D^{\ov c}F^{\un b\ov b\ov d}\}+G^{\ov a}{}_{\un b}{}^{\ov b}{}_{\un c}\{\tfrac{3}{4}D^{\ov c}D^{\un b}F^{\un c\ov d\ov e}+2D^{\un b}D^{\ov c}F^{\un c\ov d\ov e}\}+12D^{\ov c}F^{\ov d}{}_{\un b\un c}G^{\ov e\ov b\un c\ov a\un b}-12D^{\ov c}D^{\ov d}F_{\un b}{}^{\ov a}{}_{\ov f}G^{\ov b\ov f\ov e\un b}+\tfrac{1}{4}D^{\ov c}D_{\ov f}F_{\un b}{}^{\ov a\ov b}G^{\ov d\ov e\ov f\un b}-7D_{\ov f}D^{\ov b}F_{\un b}{}^{\ov d\ov e}G^{\ov a\ov c\ov f\un b}\big)+D_{\ov c}F_{\ov d\un b\un c}\big(G^{\ov a}{}_{\un d}{}^{\ov b\un b}\{-D^{\ov c}D^{\ov d}F^{\un a\un c\un d}+D^{\ov c}D^{\un c}F^{\ov d\un a\un d}-2D^{\ov c}D^{\un d}F^{\ov d\un a\un c}\}+4D^{\un a}F^{\ov c\un c}{}_{\un d}G^{\ov d\ov b\un d\ov a\un b}-\tfrac{1}{2}D^{\ov c}D^{\ov d}F^{\un c\ov a\ov b}G^{\un a\un b}+8D^{\ov c}D^{\ov d}F^{\un c\ov a}{}_{\ov e}G^{\ov b\un b\ov e\un a}+8D^{\ov c}D^{\ov d}F^{\un c\ov b}{}_{\ov e}G^{\ov a\un a\ov e\un b}-D^{\ov c}D^{\ov d}F_{\ov e}{}^{\un a\un c}G^{\ov a\ov b\ov e\un b}+4D^{\un a}D^{\ov c}F^{\ov d\un c}{}_{\un d}G^{\ov a\un b\ov b\un d}\big)+G_{\ov c\ov d\ov e\un b}\big(D_{\ov f}F^{\un a\ov b\ov c}\{-\tfrac{17}{2}D^{\ov e}D^{\ov f}F^{\un b\ov a\ov d}-7D^{\ov f}D^{\ov e}F^{\un b\ov a\ov d}\}+7D^{\ov a}F^{\un a\ov c}{}_{\ov f}D^{\ov e}D^{\ov b}F^{\un b\ov d\ov f}+2D^{\ov b}F^{\un a\ov e}{}_{\ov f}D^{\ov a}D^{\ov f}F^{\un b\ov c\ov d}+7D^{\ov d}F^{\un a\ov b}{}_{\ov f}D^{\ov e}D^{\ov c}F^{\un b\ov a\ov f}+2D^{\un a}F^{\ov b\un b}{}_{\un c}D^{\ov a}D^{\ov e}F^{\un c\ov c\ov d}-2D_{\un c}F^{\ov a\un a\un b}D^{\ov b}D^{\ov e}F^{\un c\ov c\ov d}+\tfrac{3}{8}D_{\un c}F^{\un c\ov a\ov b}D^{\un b}D^{\ov e}F^{\un a\ov c\ov d}-3D_{\ov f}F^{\un a\ov b\ov e}D^{\ov f}D^{\ov a}F^{\un b\ov c\ov d}\big)+F^{\ov a\un a}{}_{\un b}\big(D^{\ov b}D_{\ov c}F_{\un c\ov d\ov e}\{2G^{\un c\ov e\ov d\ov c\un b}+2G^{\un c\ov c\un b\ov e\ov d}\}+D_{\un c}D_{\un d}F^{\un b}{}_{\ov c\ov d}\{-\tfrac{1}{2}G^{\un c\ov b\un d\ov d\ov c}+\tfrac{1}{2}G^{\un d\ov b\un c\ov d\ov c}\}+2D_{\ov c}D^{\ov b}F_{\un c\ov d\ov e}\tilde G^{\ov e\ov d\un b\ov c\un c}+\tfrac{3}{4}D_{\ov c}D_{\un c}F^{\un b}{}_{\ov d\ov e}G^{\ov b\ov e\ov d\ov c\un c}\big)+G^{\ov a}{}_{\ov c\ov d\un b}\big(D_{\un c}F^{\un a\un b}{}_{\un d}\{2D^{\un c}D^{\ov d}F^{\un d\ov b\ov c}-2D^{\un d}D^{\ov d}F^{\un c\ov b\ov c}\}+\tfrac{7}{2}D^{\ov b}F^{\un a}{}_{\ov e\ov f}D^{\ov d}D^{\ov c}F^{\un b\ov e\ov f}-2D_{\un c}F^{\un a\un b\un c}D_{\un d}D^{\ov d}F^{\un d\ov b\ov c}+D_{\un c}F^{\un c\ov d}{}_{\ov e}D^{\un b}D^{\ov e}F^{\un a\ov b\ov c}-2D_{\ov e}F^{\un a\un b}{}_{\un c}D^{\ov e}D^{\ov d}F^{\un c\ov b\ov c}\big)+G_{\ov c\un b\un c}\big(D^{\ov c}F^{\ov b\un c}{}_{\un d}\{3D^{\un a}F^{\ov a\un b\un d}+\tfrac{5}{2}D^{\un d}F^{\ov a\un a\un b}\}-2D^{\ov a}F^{\ov c\un c}{}_{\un d}D^{\un a}F^{\ov b\un b\un d}+2D^{\ov a}F_{\ov d}{}^{\un b\un c}D^{\ov b}F^{\un a\ov c\ov d}+2D^{\ov b}F^{\ov c\un c}{}_{\un d}D^{\un d}F^{\ov a\un a\un b}-3D_{\ov d}F^{\ov a\un b\un c}D^{\ov d}F^{\un a\ov b\ov c}\big)+F^{\ov b\un a}{}_{\un b}\big(D_{\un c}D^{\ov a}F_{\un d\ov c\ov d}\{-2G^{\un c\ov d\un d\ov c\un b}+2G^{\un d\ov d\un c\ov c\un b}\}+2D_{\un c}D^{\ov a}F^{\un c}{}_{\ov c\ov d}G^{\ov d\ov c\un b}-4D_{\un c}D_{\ov c}F^{\un b}{}_{\ov d\ov e}G^{\ov a\ov e\ov d\ov c\un c}+6D_{\ov c}D^{\ov a}F_{\un c\ov d\ov e}G^{\ov c\ov e\un c\ov d\un b}\big)+G_{\ov c}{}^{\un a}{}_{\ov d\un b}\big(D_{\un c}F^{\un c\ov a\ov b}\{-\tfrac{5}{4}D_{\un d}D^{\un b}F^{\un d\ov c\ov d}+\tfrac{5}{8}D_{\un d}D^{\un d}F^{\un b\ov c\ov d}\}-8D^{\ov b}F_{\ov e}{}^{\un b}{}_{\un c}D^{\ov a}D^{\ov e}F^{\un c\ov c\ov d}-4D_{\un c}F^{\ov b\un b\un c}D_{\un d}D^{\ov a}F^{\un d\ov c\ov d}-12D_{\ov e}F^{\ov b\un b}{}_{\un c}D^{\ov e}D^{\ov a}F^{\un c\ov c\ov d}\big)+G_{\ov c\un b}{}^{\un a}{}_{\un c}\big(D_{\un d}F^{\un b\un c}{}_{\un e}\{D^{\un d}D^{\ov c}F^{\un e\ov a\ov b}-D^{\un e}D^{\ov c}F^{\un d\ov a\ov b}\}+D_{\ov d}D^{\ov c}F_{\un d}{}^{\ov a\ov b}\{-D^{\ov d}F^{\un b\un c\un d}-2D^{\un b}F^{\ov d\un c\un d}\}-D_{\un d}F^{\un b\un c\un d}D_{\un e}D^{\ov c}F^{\un e\ov a\ov b}\big)+D_{\un b}F^{\un b}{}_{\ov c\ov d}\big(-2D^{\un a}D^{\ov c}F_{\un c}{}^{\ov a}{}_{\ov e}G^{\ov b\ov e\ov d\un c}+2D_{\un c}D^{\ov c}F^{\un c\ov a}{}_{\ov e}G^{\ov b\ov e\ov d\un a}+D_{\un c}D^{\ov c}F_{\un d}{}^{\ov a\ov b}\tilde G^{\ov d\un a\un c\un d}-\tfrac{5}{8}D_{\un c}D_{\ov e}F^{\un c\ov a\ov b}G^{\ov c\ov d\ov e\un a}\big)+G_{\un b\un c\un d}\big(D_{\un e}F^{\ov b\un d\un e}\{-D^{\un a}F^{\ov a\un b\un c}+D^{\un b}F^{\ov a\un a\un c}\}-2D^{\ov a}F_{\ov c}{}^{\un a\un c}D^{\ov b}F^{\ov c\un b\un d}-\tfrac{5}{2}D_{\ov c}F^{\ov a\un a\un c}D^{\ov c}F^{\ov b\un b\un d}\big)+G^{\ov b}{}_{\ov c\ov d\un b}\big(D_{\ov e}F^{\un a\ov a}{}_{\ov f}\{-\tfrac{17}{2}D^{\ov d}D^{\ov e}F^{\un b\ov c\ov f}-7D^{\ov e}D^{\ov d}F^{\un b\ov c\ov f}\}+4D^{\un a}F_{\ov e}{}^{\un b}{}_{\un c}D^{\ov e}D^{\ov d}F^{\un c\ov a\ov c}\big)+G^{\un a}{}_{\un b\un c}\big(-2D^{\ov a}F_{\ov c}{}^{\un c}{}_{\un d}D^{\ov b}F^{\ov c\un b\un d}+D_{\un d}F^{\ov a\un b\un d}D_{\un e}F^{\ov b\un c\un e}+3D_{\ov c}F^{\ov a\un b}{}_{\un d}D^{\ov c}F^{\ov b\un c\un d}\big)+D^{\ov b}F^{\un a}{}_{\ov c\ov d}\big(-2D_{\un b}F^{\ov a}{}_{\un c}{}^{\un b}G^{\ov c\ov d\un c}-6D_{\ov e}F^{\ov a}{}_{\un b\un c}G^{\ov e\ov c\un c\ov d\un b}\big)+D_{\un b}F_{\ov c}{}^{\un a\un b}\big(D_{\un c}F^{\un c}{}_{\un d\un e}\tilde G^{\ov b\ov a\un e\ov c\un d}+D_{\un c}D_{\un d}F_{\un e}{}^{\ov a\ov b}G^{\ov c\un d\un c\un e}\big)+D_{\un b}F_{\ov c\un c\un d}G^{\ov a\ov b}{}_{\ov d}{}^{\un c}\{D^{\un b}D^{\ov c}F^{\ov d\un a\un d}-D^{\un d}D^{\ov c}F^{\ov d\un a\un b}\}+F^{\un a}\big(2D_{\un b}D_{\ov c}F_{\un c}{}^{\ov a}{}_{\ov d}\tilde G^{\ov b\ov d\un b\ov c\un c}-4D_{\un b}D_{\ov c}F_{\un c}{}^{\ov b}{}_{\ov d}\tilde G^{\ov d\ov a\un c\ov c\un b}\big)\big]$\allowbreak\ 
$+D_{\ov a}F_{\un a\ov b\ov c}\big[F_{\un b}\big(D_{\un c}F^{\un c\ov b}{}_{\ov d}\{-\tfrac{3}{2}F^{\un a\un b}{}_{\un d}D^{\ov a}F^{\un d\ov c\ov d}-9G^{\ov a\ov c\un b\ov d\un a}-3G^{\ov a\ov d\un a\ov c\un b}-3\tilde G^{\ov c\ov d\un b\ov a\un a}-3G^{\un a\ov c\ov d\ov a\un b}+\tfrac{3}{2}G^{\un b\ov c\ov d\ov a\un a}-3G^{\un a\ov a\un b\ov c\ov d}+\tfrac{3}{2}G^{\un b\ov a\un a\ov c\ov d}\}+D_{\un c}F^{\un c\ov a}{}_{\ov d}\{\tfrac{3}{4}F^{\un a\un b}{}_{\un d}D^{\ov d}F^{\un d\ov b\ov c}-3G^{\ov d\ov b\un a\ov c\un b}+3G^{\ov d\ov b\un b\ov c\un a}-\tfrac{3}{2}G^{\un a\ov c\ov b\ov d\un b}-\tfrac{3}{2}G^{\un a\ov d\un b\ov c\ov b}+\tfrac{3}{4}G^{\un b\ov d\un a\ov c\ov b}\}+D_{\ov d}F_{\un c}{}^{\ov b\ov c}\{\tfrac{1}{2}G^{\un a\ov d\ov a\un b\un c}-G^{\un a\ov d\un b\ov a\un c}+G^{\un c\ov a\un a\ov d\un b}-2G^{\un c\ov d\un a\ov a\un b}+\tfrac{1}{2}G^{\un c\ov d\un b\ov a\un a}\}+D^{\ov a}F_{\un c}{}^{\ov c}{}_{\ov d}\{2G^{\un c\ov d\ov b\un b\un a}-\tfrac{3}{2}G^{\un a\ov b\un b\ov d\un c}+5G^{\un a\ov b\un c\ov d\un b}+3G^{\un a\ov d\un b\ov b\un c}\}+D_{\un c}F^{\un a\un c}{}_{\un d}\{\tfrac{3}{2}G^{\ov a\ov b\un d\ov c\un b}+6G^{\ov a\ov c\un b\ov b\un d}+\tfrac{3}{2}\tilde G^{\ov c\ov b\un b\ov a\un d}-\tfrac{3}{4}\tilde G^{\ov c\ov b\un d\ov a\un b}\}+D_{\un c}F^{\un a\un b}{}_{\un d}\{\tfrac{1}{2}G^{\ov a\ov b\un d\ov c\un c}+\tfrac{1}{2}\tilde G^{\ov c\ov b\un c\ov a\un d}-\tfrac{1}{4}\tilde G^{\ov c\ov b\un d\ov a\un c}\}+G^{\ov b}{}_{\un c}{}^{\ov c}{}_{\un d}\{-\tfrac{1}{2}D^{\un a}D^{\ov a}F^{\un b\un c\un d}-\tfrac{1}{2}D^{\un a}D^{\un b}F^{\ov a\un c\un d}-D^{\un a}D^{\un d}F^{\ov a\un b\un c}\}+D^{\ov a}F_{\un c}{}^{\ov b\ov c}\{\tfrac{7}{16}G^{\un c\un a\un b}+\tfrac{3}{16}G^{\un c\un b\un a}\}+D_{\un c}F^{\un c\ov c}{}_{\ov d}\{-\tfrac{9}{2}G^{\ov a\ov d\un b\ov b\un a}+3\tilde G^{\ov d\ov b\un a\ov a\un b}\}+D_{\un c}F_{\ov d}{}^{\un a\un b}\{-G^{\ov a\ov c\ov b\ov d\un c}-G^{\ov d\ov c\ov b\ov a\un c}\}+D_{\un c}F_{\ov d}{}^{\un a\un c}\{-3G^{\ov a\ov c\ov b\ov d\un b}-3G^{\ov d\ov c\ov b\ov a\un b}\}+D^{\un a}D_{\ov d}F_{\un c}{}^{\ov b\ov c}\{G^{\ov a\un b\ov d\un c}-2G^{\ov a\un c\ov d\un b}\}+D_{\un c}D^{\ov a}F^{\un c\ov b}{}_{\ov d}\{\tfrac{9}{2}G^{\ov c\un a\ov d\un b}-9G^{\ov c\un b\ov d\un a}\}+D_{\un c}D^{\un a}F_{\un d}{}^{\ov b\ov c}\{\tfrac{3}{2}G^{\ov a\un b\un c\un d}+\tfrac{1}{2}G^{\ov a\un c\un b\un d}\}+D_{\un c}D_{\ov d}F^{\un a\ov b\ov c}\{G^{\ov a\un b\ov d\un c}+G^{\ov a\un c\ov d\un b}\}+D_{\un c}D_{\ov d}F^{\un b\ov b\ov c}\{\tfrac{1}{2}G^{\ov a\un a\ov d\un c}-G^{\ov a\un c\ov d\un a}\}+D_{\un c}D_{\ov d}F^{\un c\ov b\ov c}\{\tfrac{3}{2}G^{\ov a\un a\ov d\un b}-3G^{\ov a\un b\ov d\un a}\}+G^{\ov b\ov c}{}_{\ov d}{}^{\un b}\{-\tfrac{3}{2}D_{\un c}D^{\un a}F^{\un c\ov a\ov d}+\tfrac{3}{4}D_{\un c}D^{\un c}F^{\un a\ov a\ov d}\}+G^{\ov b\ov c}{}_{\ov d\un c}\{-\tfrac{1}{4}D^{\un a}D^{\un b}F^{\un c\ov a\ov d}+\tfrac{1}{2}D^{\un a}D^{\un c}F^{\un b\ov a\ov d}\}+G^{\ov c}{}_{\ov d}{}^{\ov a\un b}\{6D_{\un c}D^{\un a}F^{\un c\ov b\ov d}-3D_{\un c}D^{\un c}F^{\un a\ov b\ov d}\}+G^{\ov b\un b\ov c}{}_{\un c}\{3D_{\un d}D^{\un a}F^{\ov a\un c\un d}+\tfrac{3}{2}D_{\un d}D^{\un d}F^{\ov a\un a\un c}\}-3D^{\ov a}F^{\un a\ov c}{}_{\ov d}G^{\ov b\ov d\un b}-D^{\ov a}F^{\un b}{}_{\un c\un d}G^{\un a\ov b\un c\ov c\un d}-2D^{\un a}F^{\un b}{}_{\un c\un d}G^{\ov a\ov b\un c\ov c\un d}+\tfrac{3}{2}D_{\ov d}F^{\un a\ov b\ov c}G^{\ov d\ov a\un b}+\tfrac{9}{16}D^{\un a}D^{\ov a}F_{\un c}{}^{\ov b\ov c}G^{\un b\un c}-5D^{\un a}D^{\ov a}F_{\un c}{}^{\ov b}{}_{\ov d}G^{\ov c\un c\ov d\un b}-\tfrac{5}{2}D^{\un a}D^{\ov a}F_{\un c}{}^{\ov c}{}_{\ov d}G^{\ov b\un b\ov d\un c}-D^{\un a}D_{\un c}F^{\un b\ov b}{}_{\ov d}G^{\ov c\ov d\ov a\un c}-\tfrac{1}{2}D^{\un a}D_{\un c}F_{\un d}{}^{\ov b\ov c}G^{\ov a\un c\un b\un d}+2D_{\un c}D^{\ov a}F^{\un a\ov b}{}_{\ov d}G^{\ov c\un b\ov d\un c}-2D_{\un c}D^{\ov a}F^{\un a\ov c}{}_{\ov d}G^{\ov b\un c\ov d\un b}+\tfrac{3}{16}D_{\un c}D^{\ov a}F^{\un b\ov b\ov c}G^{\un a\un c}+\tfrac{3}{2}D_{\un c}D^{\ov a}F^{\un b\ov b}{}_{\ov d}G^{\ov c\un a\ov d\un c}+3D_{\un c}D^{\ov a}F^{\un b\ov c}{}_{\ov d}G^{\ov b\un c\ov d\un a}+\tfrac{13}{16}D_{\un c}D^{\ov a}F^{\un c\ov b\ov c}G^{\un a\un b}-\tfrac{1}{4}D_{\un c}D^{\un b}F_{\un d}{}^{\ov b\ov c}G^{\ov a\un c\un a\un d}-\tfrac{3}{4}D_{\un c}D^{\un c}F_{\un d}{}^{\ov b\ov c}G^{\ov a\un b\un a\un d}\big)+F_{\ov d\un b\un c}\big(D^{\ov d}F^{\un b\ov b}{}_{\ov e}\{-7G^{\un a\ov c\ov e\ov a\un c}+\tfrac{3}{2}G^{\un c\ov c\ov e\ov a\un a}-7G^{\un a\ov a\un c\ov c\ov e}+\tfrac{3}{2}G^{\un c\ov a\un a\ov c\ov e}\}+D^{\un c}F^{\ov d\un a}{}_{\un d}\{-10G^{\ov a\ov c\un d\ov b\un b}+G^{\un d\ov c\ov b\ov a\un b}+G^{\un d\ov a\un b\ov c\ov b}\}+D_{\un d}F^{\ov d\un a\un c}\{9G^{\ov a\ov c\un d\ov b\un b}-G^{\un d\ov c\ov b\ov a\un b}-G^{\un d\ov a\un b\ov c\ov b}\}+D^{\ov d}F_{\ov e}{}^{\un a\un b}\{-4G^{\ov a\ov c\ov b\ov e\un c}-3G^{\ov e\ov c\ov b\ov a\un c}\}+D_{\un d}F^{\ov d\un a\un d}\{G^{\un c\ov c\ov b\ov a\un b}+G^{\un c\ov a\un b\ov c\ov b}\}+D^{\ov a}D_{\un d}F^{\un b\ov b\ov c}\{-\tfrac{1}{2}G^{\ov d\un c\un a\un d}+G^{\ov d\un d\un a\un c}\}+D_{\un d}D^{\ov a}F^{\un b\ov b\ov c}\{-4G^{\ov d\un c\un a\un d}-\tilde G^{\ov d\un a\un c\un d}\}+G^{\ov a\ov d}{}_{\ov e}{}^{\un c}\{-\tfrac{3}{2}D^{\ov e}D^{\un a}F^{\un b\ov b\ov c}-2D^{\un a}D^{\ov e}F^{\un b\ov b\ov c}\}+G^{\ov a}{}_{\ov e}{}^{\ov d\un b}\{4D^{\un a}D^{\ov e}F^{\un c\ov b\ov c}-D^{\un c}D^{\ov e}F^{\un a\ov b\ov c}\}+G^{\ov b\ov c}{}_{\ov e}{}^{\un c}\{-\tfrac{3}{2}D^{\ov d}D^{\un a}F^{\un b\ov a\ov e}+\tfrac{3}{4}D^{\ov d}D^{\un b}F^{\un a\ov a\ov e}\}+G^{\ov b}{}_{\ov e}{}^{\ov d\un b}\{-12D^{\un a}D^{\ov a}F^{\un c\ov c\ov e}+2D^{\un c}D^{\ov a}F^{\un a\ov c\ov e}\}+G^{\ov c}{}_{\ov e}{}^{\ov a\un c}\{6D^{\ov d}D^{\un a}F^{\un b\ov b\ov e}-3D^{\ov d}D^{\un b}F^{\un a\ov b\ov e}\}+G^{\ov a}{}_{\un d}{}^{\ov d\un c}\{-D^{\un a}D^{\un d}F^{\un b\ov b\ov c}-D^{\un d}D^{\un a}F^{\un b\ov b\ov c}\}+G^{\ov b\un b\ov c}{}_{\un d}\{4D^{\un a}D^{\ov a}F^{\ov d\un c\un d}+4D^{\un a}D^{\ov d}F^{\ov a\un c\un d}\}+G^{\ov b}{}_{\un d}{}^{\ov c\un b}\{4D^{\un c}D^{\ov a}F^{\ov d\un a\un d}+4D^{\un c}D^{\ov d}F^{\ov a\un a\un d}\}+2D_{\un d}F^{\un d\ov a\ov d}G^{\un c\ov c\un b\ov b\un a}+D_{\ov e}F^{\ov d\un a\un c}G^{\ov e\ov c\ov b\ov a\un b}+4D^{\un a}D^{\ov d}F^{\un c\ov c}{}_{\ov e}G^{\ov b\ov e\ov a\un b}-2D^{\un c}D^{\ov d}F^{\un a\ov a}{}_{\ov e}G^{\ov b\ov c\ov e\un b}\big)+F^{\ov a}{}_{\un b\un c}\big(G^{\un b}{}_{\un d}\{-\tfrac{1}{2}D^{\un a}D^{\un c}F^{\un d\ov b\ov c}+D^{\un a}D^{\un d}F^{\un c\ov b\ov c}+\tfrac{1}{2}D^{\un c}D^{\un a}F^{\un d\ov b\ov c}-D^{\un c}D^{\un d}F^{\un a\ov b\ov c}\}+D^{\un c}F_{\ov d}{}^{\un a}{}_{\un d}\{G^{\un d\ov c\ov b\ov d\un b}+G^{\un d\ov d\un b\ov c\ov b}\}+D_{\un d}F^{\un a\un c}{}_{\un e}\{2G^{\un d\ov b\un e\ov c\un b}-2G^{\un e\ov b\un d\ov c\un b}\}+D_{\un d}F^{\un d\ov c}{}_{\ov d}\{-2G^{\un c\ov d\un a\ov b\un b}+3G^{\un c\ov d\un b\ov b\un a}\}+D_{\un d}F_{\ov d}{}^{\un a\un c}\{-G^{\un d\ov c\ov b\ov d\un b}-G^{\un d\ov d\un b\ov c\ov b}\}+D_{\un d}F_{\ov d}{}^{\un a\un d}\{G^{\un c\ov c\ov b\ov d\un b}+G^{\un c\ov d\un b\ov c\ov b}\}+D_{\ov d}F_{\ov e}{}^{\un a\un b}\{-\tfrac{5}{2}G^{\ov d\ov c\ov b\ov e\un c}-\tfrac{3}{2}G^{\ov e\ov c\ov b\ov d\un c}\}+G^{\ov b}{}_{\ov d\ov e}{}^{\un c}\{D^{\un a}D^{\ov e}F^{\un b\ov c\ov d}+\tfrac{11}{2}D^{\un b}D^{\ov e}F^{\un a\ov c\ov d}\}+G_{\ov d\ov e}{}^{\ov c\un c}\{\tfrac{3}{2}D^{\un a}D^{\ov b}F^{\un b\ov d\ov e}-\tfrac{11}{4}D^{\un b}D^{\ov b}F^{\un a\ov d\ov e}\}+G_{\ov d\un d}{}^{\un a\un b}\{\tfrac{3}{4}D^{\un c}D^{\ov d}F^{\un d\ov b\ov c}-\tfrac{11}{2}D^{\un d}D^{\ov d}F^{\un c\ov b\ov c}\}-2D_{\un d}F^{\un a\un c\un d}G^{\ov b\ov c\un b}-4D_{\un d}F^{\un a\un d}{}_{\un e}G^{\un c\ov c\un b\ov b\un e}+6D_{\un d}F^{\un d\ov b}{}_{\ov d}G^{\un c\ov c\un b\ov d\un a}-2D_{\ov d}F^{\un a\un c}{}_{\un d}G^{\ov d\ov b\un d\ov c\un b}-D_{\un d}D_{\ov d}F^{\un b\ov b\ov c}\tilde G^{\ov d\un a\un c\un d}-\tfrac{3}{2}D_{\ov d}D^{\un b}F^{\un a\ov b}{}_{\ov e}G^{\ov c\ov e\ov d\un c}\big)+F_{\un b\un c\un d}\big(D^{\un c}F^{\un a\un d}{}_{\un e}\{-\tfrac{1}{2}G^{\ov a\ov b\un e\ov c\un b}-2G^{\ov a\ov c\un b\ov b\un e}-\tfrac{1}{2}\tilde G^{\ov c\ov b\un b\ov a\un e}+\tfrac{1}{4}\tilde G^{\ov c\ov b\un e\ov a\un b}\}+D^{\un c}D^{\ov a}F^{\un d\ov b}{}_{\ov d}\{-\tfrac{3}{2}G^{\ov c\un a\ov d\un b}+3G^{\ov c\un b\ov d\un a}\}+D^{\un c}D_{\ov d}F^{\un d\ov b\ov c}\{-\tfrac{1}{2}G^{\ov a\un a\ov d\un b}+G^{\ov a\un b\ov d\un a}\}+G^{\ov a\un d}{}_{\ov d}{}^{\un c}\{-8D^{\un a}D^{\ov d}F^{\un b\ov b\ov c}+4D^{\un b}D^{\ov d}F^{\un a\ov b\ov c}\}+G^{\ov b\un b\ov c}{}_{\un e}\{D^{\un c}D^{\un a}F^{\ov a\un d\un e}-\tfrac{1}{2}D^{\un c}D^{\un d}F^{\ov a\un a\un e}\}+G^{\ov b\un d}{}_{\ov d}{}^{\un c}\{24D^{\un a}D^{\ov a}F^{\un b\ov c\ov d}-12D^{\un b}D^{\ov a}F^{\un a\ov c\ov d}\}+D^{\ov a}F^{\un a\ov c}{}_{\ov d}G^{\un c\ov b\un d\ov d\un b}-\tfrac{1}{2}D_{\ov d}F^{\un a\ov b\ov c}G^{\un c\ov d\un d\ov a\un b}+4D_{\ov d}F^{\un d\ov b\ov c}G^{\un b\ov a\un a\ov d\un c}-\tfrac{3}{16}D^{\un c}D^{\ov a}F^{\un d\ov b\ov c}G^{\un a\un b}-\tfrac{1}{2}D^{\un c}D^{\un a}F_{\un e}{}^{\ov b\ov c}G^{\ov a\un b\un d\un e}+\tfrac{1}{4}D^{\un c}D^{\un d}F_{\un e}{}^{\ov b\ov c}G^{\ov a\un b\un a\un e}-4D_{\ov d}D^{\ov a}F^{\un b\ov b\ov c}G^{\ov d\un c\un a\un d}\big)+F^{\un a}{}_{\un b\un c}\big(G^{\un c}{}_{\un d}\{-\tfrac{1}{4}D^{\ov a}D^{\un b}F^{\un d\ov b\ov c}+\tfrac{1}{2}D^{\ov a}D^{\un d}F^{\un b\ov b\ov c}-\tfrac{9}{16}D^{\un b}D^{\ov a}F^{\un d\ov b\ov c}+D^{\un d}D^{\ov a}F^{\un b\ov b\ov c}\}+D_{\ov d}F_{\un d}{}^{\ov b\ov c}\{-\tfrac{1}{2}G^{\un b\ov d\ov a\un c\un d}-\tfrac{1}{2}G^{\un b\ov a\un c\ov d\un d}+G^{\un b\ov d\un c\ov a\un d}\}+D^{\ov a}F_{\un d}{}^{\ov b\ov c}\{-\tfrac{3}{16}G^{\un b\un c\un d}+\tfrac{13}{16}G^{\un b\un d\un c}\}+D^{\ov a}F_{\un d}{}^{\ov b}{}_{\ov d}\{2G^{\un b\ov c\ov d\un c\un d}+G^{\un b\ov c\un d\ov d\un c}\}+G^{\ov a\un c}{}_{\ov d\un d}\{-4D^{\un b}D^{\ov d}F^{\un d\ov b\ov c}+8D^{\un d}D^{\ov d}F^{\un b\ov b\ov c}\}-6D^{\ov a}F^{\ov b\un b}{}_{\un d}G^{\ov c\un c\un d}+\tfrac{3}{2}D^{\ov a}F_{\un d}{}^{\ov c}{}_{\ov d}G^{\un b\ov b\un c\ov d\un d}-4D_{\un d}F^{\ov a}{}_{\un e}{}^{\un d}G^{\un b\ov b\un c\ov c\un e}-D_{\un d}F^{\un d\ov a}{}_{\ov d}G^{\un b\ov d\un c\ov c\ov b}-2D_{\un d}F^{\un d\ov c}{}_{\ov d}G^{\un b\ov a\un c\ov d\ov b}+14D_{\ov d}F^{\ov a\un b}{}_{\un d}G^{\ov d\ov b\un c\ov c\un d}\big)+G_{\ov d}{}^{\ov c\ov b}{}_{\ov e\un b}\big(-3G^{\ov d\ov a\un a\ov e\un b}+6G^{\ov d\ov a\un b\ov e\un a}+6G^{\ov d\ov e\un a\ov a\un b}-3G^{\ov d\ov e\un b\ov a\un a}+7G^{\ov e\ov a\un b\ov d\un a}-\tfrac{7}{2}G^{\ov e\ov d\un b\ov a\un a}+4\tilde G^{\ov a\ov e\un b\ov d\un a}+2\tilde G^{\ov d\ov a\un a\ov e\un b}-4G^{\un a\ov d\ov a\ov e\un b}-\tfrac{7}{2}G^{\un a\ov e\ov a\ov d\un b}+\tfrac{7}{2}G^{\un b\ov a\ov e\ov d\un a}-2G^{\un b\ov d\ov a\ov e\un a}-2G^{\un a\ov d\un b\ov e\ov a}-2G^{\un a\ov e\un b\ov d\ov a}-6G^{\un b\ov d\un a\ov a\ov e}-6G^{\un b\ov e\un a\ov a\ov d}\big)+G_{\un b\ov d\un c}{}^{\ov c\ov b}\big(\tfrac{1}{2}G^{\un a\ov d\ov a\un b\un c}-2G^{\un b\ov d\ov a\un c\un a}+\tfrac{3}{2}G^{\un c\ov a\ov d\un a\un b}+\tfrac{5}{2}G^{\un a\ov a\un b\ov d\un c}-4G^{\un a\ov a\un c\ov d\un b}+3G^{\un a\ov d\un b\ov a\un c}-2G^{\un a\ov d\un c\ov a\un b}-G^{\un b\ov a\un a\ov d\un c}-2G^{\un b\ov a\un c\ov d\un a}-2G^{\un b\ov d\un a\ov a\un c}+G^{\un b\ov d\un c\ov a\un a}+\tfrac{5}{2}G^{\un c\ov a\un a\ov d\un b}+2G^{\un c\ov a\un b\ov d\un a}+3G^{\un c\ov d\un a\ov a\un b}-G^{\un c\ov d\un b\ov a\un a}\big)+F^{\ov a\un a}{}_{\un b}\big(G^{\ov c}{}_{\un c\ov d\un d}\{\tfrac{3}{4}D^{\un b}D^{\un c}F^{\un d\ov b\ov d}-\tfrac{3}{2}D^{\un b}D^{\un d}F^{\un c\ov b\ov d}-\tfrac{7}{2}D^{\un c}D^{\un b}F^{\un d\ov b\ov d}+9D^{\un c}D^{\un d}F^{\un b\ov b\ov d}\}+D^{\ov b}F_{\un c\ov d\ov e}\{-\tfrac{7}{2}G^{\un c\ov e\ov d\ov c\un b}+\tfrac{3}{4}G^{\un b\ov c\un c\ov e\ov d}-\tfrac{7}{2}G^{\un c\ov c\un b\ov e\ov d}\}+G^{\ov c}{}_{\ov d\ov e\un c}\{\tfrac{3}{2}D^{\un b}D^{\ov e}F^{\un c\ov b\ov d}-11D^{\un c}D^{\ov e}F^{\un b\ov b\ov d}\}+G_{\ov d\ov e}{}^{\ov b}{}_{\un c}\{-\tfrac{3}{4}D^{\un b}D^{\ov c}F^{\un c\ov d\ov e}+\tfrac{7}{2}D^{\un c}D^{\ov c}F^{\un b\ov d\ov e}\}+2D_{\un c}F^{\un c\ov b}{}_{\ov d}G^{\ov d\ov c\un b}+2D_{\un c}F^{\un c\ov c}{}_{\ov d}G^{\ov b\ov d\un b}+\tfrac{3}{2}D_{\ov d}D_{\un c}F^{\un b\ov c}{}_{\ov e}G^{\ov b\ov e\ov d\un c}\big)+G_{\un b}{}^{\ov c\ov b}{}_{\ov d\un c}\big(-2G^{\un b\ov d\ov a\un c\un a}+\tfrac{3}{2}G^{\un c\ov a\ov d\un a\un b}+\tfrac{5}{2}G^{\un a\ov a\un b\ov d\un c}+3G^{\un a\ov d\un b\ov a\un c}-2G^{\un a\ov d\un c\ov a\un b}-G^{\un b\ov a\un a\ov d\un c}-2G^{\un b\ov a\un c\ov d\un a}-2G^{\un b\ov d\un a\ov a\un c}+G^{\un b\ov d\un c\ov a\un a}+\tfrac{5}{2}G^{\un c\ov a\un a\ov d\un b}+2G^{\un c\ov a\un b\ov d\un a}+3G^{\un c\ov d\un a\ov a\un b}-G^{\un c\ov d\un b\ov a\un a}\big)+D_{\ov d}F_{\un b}{}^{\ov b\ov c}\big(G^{\ov a\ov d}{}_{\ov e\un c}\{-\tfrac{3}{4}D^{\ov e}F^{\un a\un b\un c}+2D^{\un b}F^{\ov e\un a\un c}-2D^{\un c}F^{\ov e\un a\un b}\}+F^{\un a}\{\tfrac{3}{2}G^{\ov a\ov d\un b}-3G^{\ov d\ov a\un b}\}+G^{\ov d}{}_{\ov e}{}^{\ov a}{}_{\un c}\{-\tfrac{7}{2}D^{\un b}F^{\ov e\un a\un c}+\tfrac{11}{4}D^{\un c}F^{\ov e\un a\un b}\}+D^{\ov a}F^{\un b}{}_{\un c\un d}G^{\ov d\un d\un a\un c}+\tfrac{1}{4}D^{\ov d}F^{\ov a\un a}{}_{\un c}G^{\un b\un c}+D_{\un c}F^{\ov a\un b}{}_{\un d}\tilde G^{\ov d\un a\un c\un d}+4D_{\un c}F^{\ov d\un a}{}_{\un d}G^{\ov a\un c\un b\un d}\big)+D_{\ov d}F_{\un b}{}^{\ov c}{}_{\ov e}\big(G^{\ov b\ov e\ov d}{}_{\un c}\{15D^{\un a}F^{\ov a\un b\un c}-4D^{\un b}F^{\ov a\un a\un c}+\tfrac{19}{2}D^{\un c}F^{\ov a\un a\un b}\}+G^{\ov b\un a\ov e}{}_{\un c}\{-7D^{\ov a}F^{\ov d\un b\un c}-7D^{\ov d}F^{\ov a\un b\un c}\}+G^{\ov b\un b\ov e}{}_{\un c}\{14D^{\ov a}F^{\ov d\un a\un c}+14D^{\ov d}F^{\ov a\un a\un c}\}+13D^{\ov a}F^{\un a\ov e}{}_{\ov f}G^{\ov b\ov f\ov d\un b}-28D^{\ov a}F_{\un c}{}^{\ov b\ov e}\tilde G^{\ov d\un a\un b\un c}-13D^{\ov d}F^{\un b\ov e}{}_{\ov f}G^{\ov b\ov f\ov a\un a}-4D_{\ov f}F^{\un b\ov b\ov e}G^{\ov a\ov f\ov d\un a}\big)+\tilde G^{\ov c\ov b}{}_{\un b\ov d\un c}\big(8G^{\un a\ov d\ov a\un c\un b}-8G^{\un c\ov a\ov d\un a\un b}-4G^{\un a\ov a\un b\ov d\un c}+8G^{\un a\ov a\un c\ov d\un b}+4G^{\un a\ov d\un c\ov a\un b}+2G^{\un b\ov a\un a\ov d\un c}-2G^{\un b\ov d\un c\ov a\un a}-4G^{\un c\ov a\un a\ov d\un b}-8G^{\un c\ov d\un a\ov a\un b}+4G^{\un c\ov d\un b\ov a\un a}\big)+F^{\ov b}{}_{\un b\un c}\big(G^{\un b}{}_{\un d}\{\tfrac{1}{2}D^{\ov a}D^{\un a}F^{\ov c\un c\un d}-D^{\ov a}D^{\un c}F^{\ov c\un a\un d}-2D^{\un c}D^{\ov a}F^{\ov c\un a\un d}\}+G^{\ov a}{}_{\un d}{}^{\un b}\{\tfrac{5}{2}D^{\un a}F^{\ov c\un c\un d}-3D^{\un c}F^{\ov c\un a\un d}\}-3D^{\ov a}F^{\ov c\un a}{}_{\un d}G^{\un c\un d\un b}+\tfrac{5}{2}D^{\ov a}F^{\ov c\un c}{}_{\un d}G^{\un a\un d\un b}-2D^{\un c}F^{\ov a\un a}{}_{\un d}G^{\ov c\un d\un b}-2D^{\un a}D^{\ov a}F^{\un b}{}_{\ov d\ov e}G^{\ov d\ov e\ov c\un c}\big)+D^{\ov b}F_{\un b\ov d\ov e}\big(D^{\ov c}F_{\un c}{}^{\ov d\ov e}\{-2G^{\ov a\un a\un b\un c}-4G^{\ov a\un c\un a\un b}-\tfrac{3}{4}\tilde G^{\ov a\un a\un b\un c}+\tfrac{11}{2}\tilde G^{\ov a\un c\un a\un b}\}+G^{\ov d\ov e\ov c}{}_{\un c}\{-D^{\ov a}F^{\un a\un b\un c}+2D^{\un b}F^{\ov a\un a\un c}\}-12D^{\ov a}F^{\un a\ov e}{}_{\ov f}G^{\ov d\ov f\ov c\un b}-7D^{\ov c}F^{\un b\ov d}{}_{\ov f}G^{\ov e\ov f\ov a\un a}-\tfrac{7}{2}D_{\ov f}F^{\un b\ov d\ov e}G^{\ov c\ov f\ov a\un a}\big)+G^{\ov b\ov c}{}_{\ov d\un b}\big(D_{\un c}F^{\ov a\un b}{}_{\un d}\{D^{\un c}F^{\ov d\un a\un d}-D^{\un d}F^{\ov d\un a\un c}\}+D_{\ov e}F^{\ov d\un a}{}_{\un c}\{-D^{\ov a}F^{\ov e\un b\un c}-D^{\ov e}F^{\ov a\un b\un c}\}+D^{\ov a}F^{\un a}{}_{\ov e\ov f}D^{\ov d}F^{\un b\ov e\ov f}-D_{\un c}F^{\ov a\un b\un c}D_{\un d}F^{\ov d\un a\un d}-D_{\un c}F^{\un a\un b\un c}D_{\un d}F^{\un d\ov a\ov d}\big)+G_{\un b}{}^{\ov a}{}_{\un c}{}^{\ov c}{}_{\ov d}\big(2G^{\un a\ov d\ov b\un b\un c}-6G^{\un b\ov d\ov b\un c\un a}-5G^{\un c\ov d\ov b\un a\un b}+24G^{\un a\ov b\un b\ov d\un c}-12G^{\un b\ov b\un a\ov d\un c}-6G^{\un b\ov b\un c\ov d\un a}+6G^{\un c\ov b\un b\ov d\un a}\big)+G_{\un b\ov d\un c}{}^{\ov c\un a}\big(-20G^{\ov a\ov d\un b\ov b\un c}+\tfrac{21}{2}G^{\ov a\ov d\un c\ov b\un b}-14\tilde G^{\ov d\ov b\un b\ov a\un c}+6\tilde G^{\ov d\ov b\un c\ov a\un b}-3G^{\un c\ov d\ov b\ov a\un b}+3G^{\un b\ov a\un c\ov d\ov b}-3G^{\un c\ov a\un b\ov d\ov b}\big)+D^{\ov a}F_{\un b}{}^{\ov c}{}_{\ov d}\big(D_{\ov e}F_{\un c}{}^{\ov b\ov d}\{-20G^{\ov e\un b\un a\un c}+10G^{\ov e\un c\un a\un b}+\tfrac{3}{2}\tilde G^{\ov e\un c\un a\un b}\}-3D^{\ov b}F^{\un a}{}_{\ov e\ov f}G^{\ov e\ov f\ov d\un b}+\tfrac{3}{2}D_{\ov e}F^{\un a\un b}{}_{\un c}G^{\ov b\ov d\ov e\un c}-\tfrac{9}{2}F^{\un a}G^{\ov b\ov d\un b}\big)+G^{\ov a\ov b}{}_{\un b\ov d\un c}\big(-42G^{\un a\ov c\ov d\un b\un c}-34G^{\un c\ov c\ov d\un b\un a}+21G^{\un a\ov c\un b\ov d\un c}-42G^{\un a\ov c\un c\ov d\un b}-\tfrac{23}{2}G^{\un b\ov c\un a\ov d\un c}+18G^{\un c\ov c\un a\ov d\un b}\big)+G^{\ov a\ov c}{}_{\un b\ov d\un c}\big(2G^{\un b\ov d\ov b\un a\un c}+2G^{\un a\ov d\un b\ov b\un c}-2G^{\un b\ov b\un c\ov d\un a}-6G^{\un b\ov d\un c\ov b\un a}-6G^{\un c\ov b\un b\ov d\un a}+17G^{\un c\ov d\un b\ov b\un a}\big)+D^{\ov a}F_{\un b\ov d\ov e}\big(D^{\ov c}F_{\un c}{}^{\ov d\ov e}\{-3G^{\ov b\un a\un b\un c}-6\tilde G^{\ov b\un b\un a\un c}\}+6F^{\ov b\un a}{}_{\un c}G^{\ov c\ov e\un b\ov d\un c}+12D^{\ov b}F^{\un a\ov d}{}_{\ov f}G^{\ov e\ov f\ov c\un b}+D_{\ov f}F^{\un b\ov d\ov e}G^{\ov b\ov c\ov f\un a}\big)+D_{\un b}F_{\ov d\un c\un d}\big(D^{\ov a}F^{\un c\ov b\ov c}\{5G^{\ov d\un b\un a\un d}-\tfrac{9}{2}G^{\ov d\un d\un a\un b}+\tilde G^{\ov d\un a\un b\un d}\}+G^{\ov b\ov c\ov a\un c}\{D^{\un b}F^{\ov d\un a\un d}-D^{\un d}F^{\ov d\un a\un b}\}\big)+G^{\ov a\ov c}{}_{\ov d\ov e\un b}\big(31G^{\ov e\ov b\un b\ov d\un a}+5G^{\ov e\ov d\un a\ov b\un b}+10\tilde G^{\ov d\ov b\un a\ov e\un b}-21G^{\un a\ov d\ov b\ov e\un b}+20G^{\un b\ov e\un a\ov d\ov b}\big)+G^{\ov a}{}_{\un b\un c}\big(-G^{\un a\ov c\ov b\un b\un c}+\tfrac{3}{2}G^{\un b\ov c\ov b\un a\un c}+2G^{\un c\ov c\ov b\un a\un b}-\tfrac{9}{2}G^{\un c\ov c\un a\ov b\un b}+2G^{\un c\ov c\un b\ov b\un a}\big)+G_{\un b\un c}{}^{\un a}\big(\tfrac{21}{8}G^{\ov a\ov b\un b\ov c\un c}+\tilde G^{\ov c\ov b\un c\ov a\un b}-\tfrac{3}{8}G^{\un c\ov c\ov b\ov a\un b}+\tfrac{3}{8}G^{\un b\ov a\un c\ov c\ov b}-\tfrac{3}{8}G^{\un c\ov a\un b\ov c\ov b}\big)+F^{\un a}\big(D_{\un b}D_{\ov d}F_{\un c}{}^{\ov b\ov c}\{G^{\ov a\un b\ov d\un c}-2G^{\ov a\un c\ov d\un b}\}+\tfrac{7}{16}D_{\un b}D^{\ov a}F_{\un c}{}^{\ov b\ov c}G^{\un b\un c}-\tfrac{3}{2}D_{\un b}D_{\un c}F_{\un d}{}^{\ov b\ov c}G^{\ov a\un c\un b\un d}\big)+G^{\ov c}{}_{\ov d\ov e}{}^{\ov a}{}_{\un b}\big(-\tfrac{3}{2}G^{\un a\ov e\ov d\ov b\un b}+\tfrac{11}{4}G^{\un b\ov e\ov d\ov b\un a}-\tfrac{3}{2}G^{\un a\ov b\un b\ov e\ov d}+\tfrac{11}{4}G^{\un b\ov b\un a\ov e\ov d}\big)+G_{\ov d\ov e}{}^{\ov b}{}_{\un b}\big(F^{\ov c\un a}{}_{\un c}\{D^{\ov a}D^{\un b}F^{\un c\ov d\ov e}+2D^{\un b}D^{\ov a}F^{\un c\ov d\ov e}\}-\tfrac{1}{2}F^{\ov c\un b}{}_{\un c}D^{\ov a}D^{\un a}F^{\un c\ov d\ov e}-4D^{\ov c}F_{\un c}{}^{\ov d\ov e}D^{\un a}F^{\ov a\un b\un c}\big)+G_{\ov d}{}^{\ov a}{}_{\un b}\big(G^{\un a\ov c\ov b\ov d\un b}-\tfrac{1}{2}G^{\un b\ov c\ov b\ov d\un a}+G^{\un a\ov d\un b\ov c\ov b}-\tfrac{1}{2}G^{\un b\ov d\un a\ov c\ov b}\big)+G_{\ov d}{}^{\ov b}{}_{\un b}{}^{\ov c}{}_{\un c}\big(16G^{\un a\ov a\un b\ov d\un c}-8G^{\un b\ov a\un a\ov d\un c}+8G^{\un b\ov d\un c\ov a\un a}+4G^{\un c\ov a\un a\ov d\un b}\big)+G^{\ov b}{}_{\un b}{}^{\ov c}{}_{\un c}\big(D^{\ov a}F_{\ov d}{}^{\un c}{}_{\un d}\{2D^{\ov d}F^{\un a\un b\un d}-6D^{\un b}F^{\ov d\un a\un d}\}+4D_{\un d}F^{\ov a\un c\un d}D_{\un e}F^{\un a\un b\un e}+4D_{\ov d}F^{\ov a\un c}{}_{\un d}D^{\ov d}F^{\un a\un b\un d}\big)+G^{\un a}{}_{\un b\un c}\big(-\tilde G^{\ov c\ov b\un b\ov a\un c}+\tilde G^{\ov c\ov b\un c\ov a\un b}-\tfrac{5}{8}G^{\un b\ov c\ov b\ov a\un c}-\tfrac{7}{8}G^{\un c\ov a\un b\ov c\ov b}\big)+G_{\un b}{}^{\un a}{}_{\un c}\big(\tfrac{27}{8}G^{\ov a\ov c\un b\ov b\un c}-\tfrac{11}{4}G^{\ov a\ov c\un c\ov b\un b}+\tfrac{3}{4}G^{\un c\ov c\ov b\ov a\un b}+\tfrac{3}{8}G^{\un c\ov a\un b\ov c\ov b}\big)+G^{\ov a}{}_{\ov d}{}^{\ov b}{}_{\ov e\un b}\big(-\tfrac{5}{2}G^{\ov e\ov c\un a\ov d\un b}-\tfrac{31}{2}G^{\ov e\ov d\un b\ov c\un a}+11G^{\un a\ov e\un b\ov c\ov d}\big)+G^{\ov a}{}_{\ov d\ov e}{}^{\ov c}{}_{\un b}\big(-3\tilde G^{\ov e\ov d\un b\ov b\un a}-\tfrac{7}{2}G^{\un a\ov e\ov d\ov b\un b}-\tfrac{7}{2}G^{\un a\ov b\un b\ov e\ov d}\big)+G_{\ov d\ov e}{}^{\ov b\ov a}{}_{\un b}\big(-\tfrac{5}{2}G^{\ov d\ov c\un a\ov e\un b}+7G^{\un a\ov d\un b\ov c\ov e}-19G^{\un b\ov d\un a\ov c\ov e}\big)+G^{\ov a}{}_{\ov d\un b}\big(-\tfrac{1}{2}G^{\un a\ov c\ov b\ov d\un b}-\tfrac{1}{2}G^{\un a\ov d\un b\ov c\ov b}-\tfrac{1}{2}G^{\un b\ov d\un a\ov c\ov b}\big)+\tilde G_{\ov d}{}^{\ov b}{}_{\un b}{}^{\ov a}{}_{\un c}\big(10G^{\un b\ov c\un a\ov d\un c}+4G^{\un b\ov c\un c\ov d\un a}+28G^{\un b\ov d\un a\ov c\un c}\big)+G_{\ov d}{}^{\un a}{}_{\un b}\big(\tfrac{13}{16}G^{\ov a\ov c\ov b\ov d\un b}-6G^{\ov a\ov d\ov b\ov c\un b}-2G^{\ov d\ov c\ov b\ov a\un b}\big)+G_{\un b}{}^{\ov c}{}_{\ov d}{}^{\ov a}{}_{\un c}\big(-5G^{\un c\ov d\ov b\un a\un b}-2G^{\un b\ov d\un a\ov b\un c}+6G^{\un c\ov b\un b\ov d\un a}\big)+D_{\un b}F^{\ov a}{}_{\un c}{}^{\un b}\big(6D_{\un d}F^{\un d\ov b}{}_{\ov d}G^{\ov c\un c\ov d\un a}+3D_{\un d}F^{\un d\ov c}{}_{\ov d}G^{\ov b\un a\ov d\un c}\big)+D_{\un b}F^{\un b\ov a}{}_{\ov d}\big(-4D_{\un c}F^{\un c\ov c}{}_{\ov e}G^{\ov b\ov e\ov d\un a}-D_{\un c}F^{\un c\ov d}{}_{\ov e}G^{\ov b\ov c\ov e\un a}\big)+D_{\ov d}F_{\un b\ov e\ov f}\big(3D^{\ov a}F^{\un a\ov b\ov d}G^{\ov e\ov f\ov c\un b}-2D^{\ov c}F^{\un a\ov e\ov f}G^{\ov a\ov d\ov b\un b}\big)+G^{\ov a}{}_{\ov d\ov e}{}^{\ov b}{}_{\un b}\big(-\tfrac{7}{2}G^{\un b\ov e\ov d\ov c\un a}-\tfrac{7}{2}G^{\un b\ov c\un a\ov e\ov d}\big)+G^{\ov b\ov c\ov a}{}_{\un b}\big(-D_{\un c}F_{\ov d}{}^{\un a\un c}D_{\un d}F^{\ov d\un b\un d}-D_{\ov d}F_{\ov e}{}^{\un a}{}_{\un c}D^{\ov d}F^{\ov e\un b\un c}\big)+G^{\ov c}{}_{\ov d\un b}\big(-G^{\un b\ov d\ov b\ov a\un a}-G^{\un b\ov a\un a\ov d\ov b}\big)+G_{\ov d}{}^{\ov b}{}_{\un b}\big(-G^{\un b\ov c\ov d\ov a\un a}-G^{\un b\ov a\un a\ov c\ov d}\big)+G^{\ov a}{}_{\ov d\un b}{}^{\ov c}{}_{\un c}\big(40G^{\un a\ov d\ov b\un b\un c}+21G^{\un a\ov d\un b\ov b\un c}\big)+G_{\un b\ov d}{}^{\ov b\ov a}{}_{\un c}\big(-10G^{\un a\ov c\un c\ov d\un b}+13G^{\un c\ov c\un a\ov d\un b}\big)+G_{\un b}{}^{\ov a}{}_{\un c\ov d}{}^{\ov b}\big(-20G^{\un a\ov c\un c\ov d\un b}+6G^{\un c\ov c\un a\ov d\un b}\big)-2F^{\ov c}{}_{\un b\un c}D^{\un a}D^{\ov a}F^{\ov b\un c}{}_{\un d}G^{\un b\un d}-6D^{\ov a}F^{\ov c}{}_{\un b\un c}D^{\ov b}F^{\un a}{}_{\ov d\ov e}G^{\ov d\un b\ov e\un c}+7D_{\ov d}F^{\un a\ov c}{}_{\ov e}D_{\ov f}F_{\un b}{}^{\ov b\ov e}G^{\ov a\ov d\ov f\un b}-\tfrac{17}{16}G^{\ov a\ov c\ov b}{}_{\ov d\un b}G^{\ov d\un b\un a}-2G^{\ov b}{}_{\ov d\ov e}{}^{\ov c}{}_{\un b}\tilde G^{\ov e\ov d\un b\ov a\un a}+12G^{\ov c}{}_{\ov d\ov e}{}^{\ov b}{}_{\un b}G^{\ov a\ov e\un b\ov d\un a}-16G_{\ov d}{}^{\ov c}{}_{\ov e}{}^{\ov a}{}_{\un b}G^{\un a\ov e\ov b\ov d\un b}-20G_{\ov d}{}^{\ov c}{}_{\un b}{}^{\ov b}{}_{\un c}G^{\un a\ov d\ov a\un b\un c}+28\tilde G^{\ov c}{}_{\ov d\un b}{}^{\ov a}{}_{\un c}G^{\un a\ov d\ov b\un c\un b}\big]$\allowbreak\ 
$+G_{\ov a\un a\ov b\un b}\big[F_{\ov c\un c\un d}\big(D^{\ov c}F_{\ov d}{}^{\un b\un c}\{3D^{\ov d}D^{\un a}F^{\un d\ov a\ov b}-\tfrac{3}{2}D^{\ov d}D^{\un d}F^{\un a\ov a\ov b}+7D^{\un a}D^{\ov d}F^{\un d\ov a\ov b}-\tfrac{3}{2}D^{\un d}D^{\ov d}F^{\un a\ov a\ov b}\}+D_{\un e}F^{\ov c\un b\un e}\{-4D^{\un d}D^{\un a}F^{\un c\ov a\ov b}+D^{\un d}D^{\un c}F^{\un a\ov a\ov b}\}+D_{\un e}F^{\un a\un b\un c}\{D^{\un d}D^{\ov c}F^{\un e\ov a\ov b}-D^{\un e}D^{\ov c}F^{\un d\ov a\ov b}\}+D_{\ov d}F^{\ov c\un b\un d}\{-4D^{\ov d}D^{\un a}F^{\un c\ov a\ov b}+D^{\ov d}D^{\un c}F^{\un a\ov a\ov b}\}+4F_{\ov d}{}^{\un b\un c}D^{\un d}D^{\ov c}D^{\ov d}F^{\un a\ov a\ov b}+D^{\un d}F^{\un a\un b\un c}D_{\un e}D^{\ov c}F^{\un e\ov a\ov b}+4D_{\ov d}F^{\ov c\un a\un d}D^{\un b}D^{\ov d}F^{\un c\ov a\ov b}+D_{\ov d}F^{\un a\un b\un c}D^{\ov d}D^{\ov c}F^{\un d\ov a\ov b}-\tfrac{3}{2}D_{\ov d}F^{\un a\un b\un d}D^{\ov c}D^{\ov d}F^{\un c\ov a\ov b}\big)+F_{\un c}\big(F_{\ov c}{}^{\un b}{}_{\un d}\{D^{\un d}D^{\ov c}D^{\un a}F^{\un c\ov a\ov b}-\tfrac{1}{2}D^{\un d}D^{\ov c}D^{\un c}F^{\un a\ov a\ov b}+D^{\un d}D^{\un a}D^{\ov c}F^{\un c\ov a\ov b}-\tfrac{1}{2}D^{\un d}D^{\un c}D^{\ov c}F^{\un a\ov a\ov b}\}+D_{\un d}F^{\un d\ov a}{}_{\ov c}\{3D^{\un a}D^{\un b}F^{\un c\ov b\ov c}-\tfrac{3}{2}D^{\un a}D^{\un c}F^{\un b\ov b\ov c}+\tfrac{3}{4}D^{\un c}D^{\un a}F^{\un b\ov b\ov c}-\tfrac{3}{2}D^{\un c}D^{\un b}F^{\un a\ov b\ov c}\}+D_{\un d}F_{\ov c}{}^{\un b\un d}\{3D^{\ov c}D^{\un a}F^{\un c\ov a\ov b}-\tfrac{3}{2}D^{\ov c}D^{\un c}F^{\un a\ov a\ov b}+3D^{\un a}D^{\ov c}F^{\un c\ov a\ov b}-\tfrac{3}{2}D^{\un c}D^{\ov c}F^{\un a\ov a\ov b}\}-\tfrac{3}{2}D_{\ov c}F^{\un a\un b\un c}D_{\un d}D^{\ov c}F^{\un d\ov a\ov b}-\tfrac{1}{2}D_{\ov c}F^{\un a\un b}{}_{\un d}D^{\un d}D^{\ov c}F^{\un c\ov a\ov b}\big)+D_{\un c}D^{\un a}F_{\un d}{}^{\ov a}{}_{\ov c}\big(-6G^{\un c\ov b\ov c\un d\un b}-\tfrac{3}{2}G^{\un b\ov b\un c\ov c\un d}+12G^{\un b\ov b\un d\ov c\un c}+6G^{\un c\ov b\un d\ov c\un b}+6G^{\un c\ov c\un b\ov b\un d}-4G^{\un c\ov c\un d\ov b\un b}-6G^{\un d\ov b\un c\ov c\un b}-12G^{\un d\ov c\un b\ov b\un c}+4G^{\un d\ov c\un c\ov b\un b}\big)+D_{\un c}D^{\un a}F_{\ov c}{}^{\un b}{}_{\un d}\big(4G^{\ov c\ov a\un d\ov b\un c}-2G^{\ov c\ov b\un d\ov a\un c}+4\tilde G^{\ov a\ov b\un d\ov c\un c}+2\tilde G^{\ov b\ov a\un c\ov c\un d}-2G^{\un c\ov b\ov a\ov c\un d}+2G^{\un d\ov b\ov a\ov c\un c}-2G^{\un c\ov c\un d\ov b\ov a}+2G^{\un d\ov c\un c\ov b\ov a}\big)+D_{\un c}D_{\un d}F^{\un a\ov a}{}_{\ov c}\big(3G^{\un c\ov b\ov c\un d\un b}-\tfrac{23}{2}G^{\un b\ov b\un c\ov c\un d}-6G^{\un b\ov b\un d\ov c\un c}-3G^{\un c\ov b\un d\ov c\un b}-4G^{\un c\ov c\un b\ov b\un d}+\tfrac{5}{2}G^{\un c\ov c\un d\ov b\un b}+3G^{\un d\ov b\un c\ov c\un b}-\tfrac{5}{2}G^{\un d\ov c\un c\ov b\un b}\big)+G_{\ov c}{}^{\ov b\ov a}{}_{\ov d\un c}\big(D^{\ov c}D^{\ov d}F^{\un a\un b\un c}+2D^{\ov c}D^{\un a}F^{\ov d\un b\un c}+D^{\ov c}D^{\un c}F^{\ov d\un a\un b}+\tfrac{3}{2}D^{\ov d}D^{\ov c}F^{\un a\un b\un c}+3D^{\ov d}D^{\un a}F^{\ov c\un b\un c}+\tfrac{3}{2}D^{\ov d}D^{\un c}F^{\ov c\un a\un b}+4D^{\un c}D^{\ov c}F^{\ov d\un a\un b}+4D^{\un c}D^{\ov d}F^{\ov c\un a\un b}\big)+G^{\ov b}{}_{\ov c\ov d\un c}\big(4D^{\un b}D^{\ov d}D^{\un a}F^{\un c\ov a\ov c}-2D^{\un b}D^{\ov d}D^{\un c}F^{\un a\ov a\ov c}+2D^{\un b}D^{\un a}D^{\ov d}F^{\un c\ov a\ov c}+2D^{\un b}D^{\un c}D^{\ov d}F^{\un a\ov a\ov c}-4D^{\un c}D^{\ov d}D^{\un a}F^{\un b\ov a\ov c}+2D^{\un c}D^{\ov d}D^{\un b}F^{\un a\ov a\ov c}-4D^{\un c}D^{\un a}D^{\ov d}F^{\un b\ov a\ov c}+2D^{\un c}D^{\un b}D^{\ov d}F^{\un a\ov a\ov c}\big)+F_{\ov c}{}^{\un b}{}_{\un c}\big(F^{\un a}{}_{\un d\un e}\{D^{\un d}D^{\un c}D^{\ov c}F^{\un e\ov a\ov b}-\tfrac{1}{2}D^{\un d}D^{\un e}D^{\ov c}F^{\un c\ov a\ov b}\}+D_{\ov d}F^{\ov c\un a}{}_{\un d}\{2D^{\ov d}D^{\un c}F^{\un d\ov a\ov b}+4D^{\un c}D^{\ov d}F^{\un d\ov a\ov b}\}+F^{\un a}\{-3D_{\un d}D^{\un c}D^{\ov c}F^{\un d\ov a\ov b}+\tfrac{3}{2}D_{\un d}D^{\un d}D^{\ov c}F^{\un c\ov a\ov b}\}+2D_{\un d}F^{\ov c\un a\un d}D_{\un e}D^{\un c}F^{\un e\ov a\ov b}\big)+D^{\un b}D_{\ov c}F_{\un c}{}^{\ov b}{}_{\ov d}\big(16G^{\ov c\ov a\un a\ov d\un c}-20G^{\ov c\ov a\un c\ov d\un a}-20G^{\ov c\ov d\un a\ov a\un c}+16G^{\ov c\ov d\un c\ov a\un a}-14\tilde G^{\ov d\ov a\un a\ov c\un c}+16G^{\un a\ov d\ov a\ov c\un c}+4G^{\un c\ov d\ov a\ov c\un a}\big)+D_{\un c}D_{\ov c}F^{\un a\un b}{}_{\un d}\big(4G^{\ov c\ov a\un d\ov b\un c}-2\tilde G^{\ov a\ov b\un c\ov c\un d}+2\tilde G^{\ov a\ov b\un d\ov c\un c}-G^{\un c\ov b\ov a\ov c\un d}+G^{\un d\ov b\ov a\ov c\un c}-G^{\un c\ov c\un d\ov b\ov a}+G^{\un d\ov c\un c\ov b\ov a}\big)+G_{\ov c\un c}{}^{\un b}{}_{\un d}\big(-4D^{\un c}D^{\ov c}D^{\un a}F^{\un d\ov a\ov b}+2D^{\un c}D^{\ov c}D^{\un d}F^{\un a\ov a\ov b}-4D^{\un c}D^{\un a}D^{\ov c}F^{\un d\ov a\ov b}+2D^{\un c}D^{\un d}D^{\ov c}F^{\un a\ov a\ov b}+4D^{\un d}D^{\ov c}D^{\un a}F^{\un c\ov a\ov b}-2D^{\un d}D^{\ov c}D^{\un c}F^{\un a\ov a\ov b}+2D^{\un d}D^{\un a}D^{\ov c}F^{\un c\ov a\ov b}\big)+D_{\un c}D^{\un b}F_{\un d}{}^{\ov a}{}_{\ov c}\big(G^{\un d\ov b\ov c\un a\un c}+2G^{\un c\ov b\un a\ov c\un d}+2G^{\un c\ov b\un d\ov c\un a}+2G^{\un c\ov c\un d\ov b\un a}-2G^{\un d\ov b\un c\ov c\un a}-2G^{\un d\ov c\un c\ov b\un a}\big)+D_{\un c}D_{\un d}F_{\ov c}{}^{\un a\un b}\big(2\tilde G^{\ov a\ov b\un d\ov c\un c}-2\tilde G^{\ov b\ov a\un c\ov c\un d}-G^{\un c\ov b\ov a\ov c\un d}+G^{\un d\ov b\ov a\ov c\un c}-G^{\un c\ov c\un d\ov b\ov a}+G^{\un d\ov c\un c\ov b\ov a}\big)+G^{\ov a}{}_{\ov c\ov d\un c}\big(3D^{\ov d}D^{\un a}D^{\un b}F^{\un c\ov b\ov c}-\tfrac{3}{2}D^{\ov d}D^{\un a}D^{\un c}F^{\un b\ov b\ov c}+\tfrac{3}{4}D^{\ov d}D^{\un c}D^{\un a}F^{\un b\ov b\ov c}-\tfrac{3}{2}D^{\ov d}D^{\un c}D^{\un b}F^{\un a\ov b\ov c}+2D^{\un b}D^{\un a}D^{\ov d}F^{\un c\ov b\ov c}-4D^{\un b}D^{\un c}D^{\ov d}F^{\un a\ov b\ov c}\big)+G_{\un c}{}^{\ov a\un a}{}_{\ov c\un d}\big(7D^{\un b}D^{\un c}F^{\un d\ov b\ov c}-14D^{\un b}D^{\un d}F^{\un c\ov b\ov c}-\tfrac{3}{2}D^{\un c}D^{\un b}F^{\un d\ov b\ov c}+\tfrac{17}{2}D^{\un c}D^{\un d}F^{\un b\ov b\ov c}-6D^{\un d}D^{\un b}F^{\un c\ov b\ov c}+3D^{\un d}D^{\un c}F^{\un b\ov b\ov c}\big)+D^{\un a}D_{\un c}F_{\un d}{}^{\ov a}{}_{\ov c}\big(-8G^{\un b\ov b\un c\ov c\un d}+16G^{\un b\ov b\un d\ov c\un c}-4G^{\un b\ov c\un c\ov b\un d}+4G^{\un b\ov c\un d\ov b\un c}-4G^{\un d\ov c\un b\ov b\un c}\big)+D^{\un a}D_{\un c}F_{\un d}{}^{\ov b}{}_{\ov c}\big(-4G^{\un b\ov a\un d\ov c\un c}-4G^{\un b\ov c\un c\ov a\un d}+G^{\un b\ov c\un d\ov a\un c}+8G^{\un d\ov a\un b\ov c\un c}+2G^{\un d\ov c\un b\ov a\un c}\big)+D_{\un c}D^{\un b}F_{\un d}{}^{\ov a\ov b}\big(-\tfrac{1}{4}G^{\un a\un c\un d}+\tfrac{3}{4}G^{\un c\un a\un d}+\tfrac{3}{4}G^{\un c\un d\un a}+\tfrac{3}{4}G^{\un d\un a\un c}-\tfrac{3}{4}G^{\un d\un c\un a}\big)+D_{\un c}D_{\un d}F^{\un b\ov a\ov b}\big(\tfrac{13}{8}G^{\un a\un c\un d}-\tfrac{3}{2}G^{\un c\un a\un d}-\tfrac{3}{8}G^{\un c\un d\un a}-\tfrac{3}{8}G^{\un d\un a\un c}+\tfrac{3}{8}G^{\un d\un c\un a}\big)+D_{\un c}D_{\ov c}F^{\un a\ov a}{}_{\ov d}\big(-18G^{\ov c\ov b\un b\ov d\un c}+14G^{\ov c\ov d\un b\ov b\un c}-18G^{\ov c\ov d\un c\ov b\un b}+16G^{\un b\ov b\ov d\ov c\un c}+12G^{\un b\ov c\un c\ov b\ov d}\big)+D_{\un c}D_{\ov c}F^{\un b\ov a}{}_{\ov d}\big(24G^{\ov c\ov b\un a\ov d\un c}-4G^{\ov c\ov d\un a\ov b\un c}+24G^{\ov c\ov d\un c\ov b\un a}+24\tilde G^{\ov b\ov d\un a\ov c\un c}-4\tilde G^{\ov b\ov d\un c\ov c\un a}\big)+D_{\ov c}D^{\un a}F_{\un c}{}^{\ov a}{}_{\ov d}\big(-14G^{\ov c\ov b\un c\ov d\un b}-14G^{\ov c\ov d\un b\ov b\un c}+8G^{\ov c\ov d\un c\ov b\un b}+4\tilde G^{\ov b\ov d\un b\ov c\un c}-4G^{\un b\ov c\un c\ov b\ov d}\big)+D_{\ov c}D_{\un c}F^{\un a\ov a}{}_{\ov d}\big(7G^{\ov c\ov b\un c\ov d\un b}+8G^{\ov c\ov d\un b\ov b\un c}-\tfrac{9}{2}G^{\ov c\ov d\un c\ov b\un b}-2\tilde G^{\ov b\ov d\un b\ov c\un c}+2G^{\un b\ov c\un c\ov b\ov d}\big)+G_{\ov c\ov d}{}^{\ov b}{}_{\un c}\big(D^{\un a}D^{\un b}D^{\ov a}F^{\un c\ov c\ov d}-2D^{\un a}D^{\un c}D^{\ov a}F^{\un b\ov c\ov d}+D^{\un b}D^{\un a}D^{\ov a}F^{\un c\ov c\ov d}-2D^{\un c}D^{\un a}D^{\ov a}F^{\un b\ov c\ov d}+D^{\un c}D^{\un b}D^{\ov a}F^{\un a\ov c\ov d}\big)+G_{\ov c}{}^{\ov b}{}_{\un c}\big(-2D^{\un a}D^{\un c}F^{\un b\ov a\ov c}-2D^{\un b}D^{\un a}F^{\un c\ov a\ov c}+2D^{\un b}D^{\un c}F^{\un a\ov a\ov c}+D^{\un c}D^{\un a}F^{\un b\ov a\ov c}-\tfrac{1}{2}D^{\un c}D^{\un b}F^{\un a\ov a\ov c}\big)+G^{\ov b}{}_{\un c\un d}\big(D^{\un a}D^{\un b}F^{\ov a\un c\un d}-2D^{\un a}D^{\un c}F^{\ov a\un b\un d}+D^{\un b}D^{\un a}F^{\ov a\un c\un d}-2D^{\un c}D^{\un a}F^{\ov a\un b\un d}+D^{\un c}D^{\un b}F^{\ov a\un a\un d}\big)+F^{\un a\un b}{}_{\un c}\big(D_{\un d}F_{\ov c}{}^{\un c}{}_{\un e}\{-D^{\un d}D^{\ov c}F^{\un e\ov a\ov b}+D^{\un e}D^{\ov c}F^{\un d\ov a\ov b}\}+D_{\un d}F_{\ov c}{}^{\un c\un d}D_{\un e}D^{\ov c}F^{\un e\ov a\ov b}+D_{\ov c}F_{\ov d}{}^{\un c}{}_{\un d}D^{\ov c}D^{\ov d}F^{\un d\ov a\ov b}\big)+D^{\un a}D^{\ov a}F_{\un c\ov c\ov d}\big(12G^{\ov b\ov c\un b\ov d\un c}+6\tilde G^{\ov d\ov c\un c\ov b\un b}-\tfrac{11}{2}G^{\un c\ov d\ov c\ov b\un b}-\tfrac{11}{2}G^{\un c\ov b\un b\ov d\ov c}\big)+D^{\un a}D_{\un c}F_{\un d}{}^{\ov a\ov b}\big(-G^{\un b\un c\un d}+2G^{\un b\un d\un c}+\tfrac{3}{4}G^{\un c\un b\un d}-\tfrac{3}{2}G^{\un d\un b\un c}\big)+D^{\un b}D^{\ov a}F_{\un c\ov c\ov d}\big(-8G^{\ov b\ov c\un a\ov d\un c}-4\tilde G^{\ov d\ov c\un c\ov b\un a}-2G^{\un a\ov d\ov c\ov b\un c}-2G^{\un a\ov b\un c\ov d\ov c}\big)+D_{\un c}D^{\ov a}F^{\un b}{}_{\ov c\ov d}\big(16G^{\ov b\ov c\un a\ov d\un c}+8\tilde G^{\ov d\ov c\un c\ov b\un a}+3G^{\un a\ov d\ov c\ov b\un c}+3G^{\un a\ov b\un c\ov d\ov c}\big)+D_{\un c}D^{\ov b}F^{\un b}{}_{\ov c\ov d}\big(12G^{\ov a\ov d\un a\ov c\un c}-8G^{\ov a\ov d\un c\ov c\un a}-6\tilde G^{\ov d\ov c\un c\ov a\un a}-\tfrac{11}{2}G^{\un a\ov a\un c\ov d\ov c}\big)+D_{\un c}D^{\un a}F_{\un d}{}^{\ov b}{}_{\ov c}\big(2G^{\un c\ov c\ov a\un d\un b}-2G^{\un b\ov a\un c\ov c\un d}-5G^{\un b\ov c\un d\ov a\un c}+2G^{\un d\ov c\un b\ov a\un c}\big)+D_{\un c}D_{\ov c}F^{\un b\ov b}{}_{\ov d}\big(12G^{\ov c\ov a\un c\ov d\un a}+10\tilde G^{\ov a\ov d\un c\ov c\un a}+16\tilde G^{\ov d\ov a\un a\ov c\un c}+G^{\un c\ov d\ov a\ov c\un a}\big)+G^{\ov b}{}_{\un c\ov c\un d}\big(D^{\un b}D^{\un a}D^{\un c}F^{\un d\ov a\ov c}-2D^{\un b}D^{\un a}D^{\un d}F^{\un c\ov a\ov c}-2D^{\un c}D^{\un a}D^{\un b}F^{\un d\ov a\ov c}+4D^{\un c}D^{\un a}D^{\un d}F^{\un b\ov a\ov c}\big)+\tilde G_{\ov c}{}^{\un a}{}_{\un c\un d}\big(D^{\un c}D^{\ov c}D^{\un b}F^{\un d\ov a\ov b}-\tfrac{1}{2}D^{\un c}D^{\ov c}D^{\un d}F^{\un b\ov a\ov b}+D^{\un c}D^{\un b}D^{\ov c}F^{\un d\ov a\ov b}-\tfrac{1}{2}D^{\un c}D^{\un d}D^{\ov c}F^{\un b\ov a\ov b}\big)+D^{\un a}D_{\ov c}F_{\un c}{}^{\ov b}{}_{\ov d}\big(-10G^{\ov c\ov a\un b\ov d\un c}-4G^{\un b\ov d\ov a\ov c\un c}-4G^{\un b\ov c\un c\ov d\ov a}\big)+D^{\un b}D_{\ov c}F_{\un c}{}^{\ov a}{}_{\ov d}\big(-4G^{\ov c\ov b\un c\ov d\un a}-12G^{\ov c\ov d\un c\ov b\un a}-12\tilde G^{\ov b\ov d\un a\ov c\un c}\big)+D_{\un c}D_{\un d}F^{\un a\ov b}{}_{\ov c}\big(8G^{\un b\ov a\un c\ov c\un d}+8G^{\un b\ov c\un d\ov a\un c}+2G^{\un c\ov c\un b\ov a\un d}\big)+D_{\un c}D_{\un d}F^{\un b\ov a}{}_{\ov c}\big(-8G^{\un c\ov b\un a\ov c\un d}-2G^{\un c\ov c\un d\ov b\un a}+2G^{\un d\ov c\un c\ov b\un a}\big)+D_{\un c}D_{\un d}F^{\un b\ov b}{}_{\ov c}\big(G^{\un a\ov c\ov a\un c\un d}-\tfrac{5}{2}G^{\un d\ov c\ov a\un a\un c}+4G^{\un d\ov c\un a\ov a\un c}\big)+D_{\un c}D_{\ov c}F^{\un a\ov b}{}_{\ov d}\big(8G^{\un b\ov d\ov a\ov c\un c}-2G^{\un c\ov d\ov a\ov c\un b}+8G^{\un b\ov c\un c\ov d\ov a}\big)+D_{\ov c}D^{\un b}F_{\un c}{}^{\ov b}{}_{\ov d}\big(\tfrac{21}{2}G^{\ov c\ov a\un a\ov d\un c}+8\tilde G^{\ov d\ov a\un c\ov c\un a}+10G^{\un a\ov d\ov a\ov c\un c}\big)+D_{\ov c}D_{\un c}F^{\un b\ov a}{}_{\ov d}\big(16G^{\ov c\ov b\un a\ov d\un c}-2G^{\ov c\ov d\un a\ov b\un c}+2G^{\ov c\ov d\un c\ov b\un a}\big)+D_{\ov c}D_{\un c}F^{\un b\ov b}{}_{\ov d}\big(-\tfrac{23}{2}G^{\ov c\ov a\un a\ov d\un c}-4\tilde G^{\ov d\ov a\un c\ov c\un a}-5G^{\un a\ov d\ov a\ov c\un c}\big)+G_{\ov c\un c}{}^{\un b}\big(\tfrac{5}{4}D^{\ov c}D^{\un a}F^{\un c\ov a\ov b}-\tfrac{5}{8}D^{\ov c}D^{\un c}F^{\un a\ov a\ov b}+2D^{\un a}D^{\ov c}F^{\un c\ov a\ov b}\big)+G_{\ov c\un c}{}^{\un a}{}_{\un d}\big(4D^{\un b}D^{\un c}D^{\ov c}F^{\un d\ov a\ov b}-2D^{\un b}D^{\un d}D^{\ov c}F^{\un c\ov a\ov b}-2D^{\un d}D^{\un c}D^{\ov c}F^{\un b\ov a\ov b}\big)+F^{\un b}{}_{\un c\un d}\big(-4D_{\un e}F_{\ov c}{}^{\un a\un e}D^{\un c}D^{\ov c}F^{\un d\ov a\ov b}-14D_{\ov c}F_{\ov d}{}^{\un a\un c}D^{\ov c}D^{\ov d}F^{\un d\ov a\ov b}\big)+D^{\ov a}D_{\ov c}F^{\un b}{}_{\ov d\ov e}\big(4G^{\ov b\ov e\ov d\ov c\un a}+4G^{\ov c\ov e\ov d\ov b\un a}\big)+D^{\ov b}D_{\ov c}F^{\un b}{}_{\ov d\ov e}\big(-2G^{\ov a\ov e\ov d\ov c\un a}-2G^{\ov c\ov e\ov d\ov a\un a}\big)+D^{\un a}D_{\ov c}F_{\un c}{}^{\ov a}{}_{\ov d}\big(-16\tilde G^{\ov b\ov d\un c\ov c\un b}-12G^{\un b\ov c\un c\ov b\ov d}\big)+D^{\un b}D^{\ov b}F_{\un c\ov c\ov d}\big(16G^{\ov a\ov d\un c\ov c\un a}+6G^{\un a\ov a\un c\ov d\ov c}\big)+D^{\un b}D_{\un c}F_{\un d}{}^{\ov a}{}_{\ov c}\big(2G^{\un a\ov b\un c\ov c\un d}-4G^{\un c\ov b\un a\ov c\un d}\big)+D^{\un b}D_{\un c}F_{\ov c}{}^{\un a}{}_{\un d}\big(2\tilde G^{\ov a\ov b\un c\ov c\un d}-4\tilde G^{\ov a\ov b\un d\ov c\un c}\big)+D^{\un b}D_{\ov c}F_{\ov d}{}^{\un a}{}_{\un c}\big(4G^{\ov c\ov a\ov b\ov d\un c}+4G^{\ov d\ov a\ov b\ov c\un c}\big)+D_{\un c}D^{\ov a}F^{\un a}{}_{\ov c\ov d}\big(3G^{\un c\ov d\ov c\ov b\un b}+3G^{\un c\ov b\un b\ov d\ov c}\big)+D_{\un c}D^{\ov a}F^{\un c}{}_{\ov c\ov d}\big(G^{\un b\ov d\ov c\ov b\un a}+G^{\un b\ov b\un a\ov d\ov c}\big)+D_{\un c}D^{\ov b}F^{\un c}{}_{\ov c\ov d}\big(-\tfrac{1}{2}G^{\un b\ov d\ov c\ov a\un a}-\tfrac{1}{2}G^{\un b\ov a\un a\ov d\ov c}\big)+D_{\un c}D^{\un a}F^{\un c\ov a}{}_{\ov c}\big(-6G^{\ov b\ov c\un b}+4G^{\ov c\ov b\un b}\big)+D_{\un c}D^{\un b}F^{\un c\ov a}{}_{\ov c}\big(-2G^{\ov b\ov c\un a}-2G^{\ov c\ov b\un a}\big)+D_{\un c}D^{\un b}F_{\un d}{}^{\ov b}{}_{\ov c}\big(-2G^{\un a\ov c\ov a\un c\un d}+6G^{\un d\ov c\ov a\un a\un c}\big)+D_{\un c}D^{\un c}F^{\un a\ov a}{}_{\ov c}\big(3G^{\ov b\ov c\un b}-\tfrac{5}{2}G^{\ov c\ov b\un b}\big)+D_{\un c}D_{\un d}F^{\un a\un b}{}_{\un e}\big(2G^{\un c\ov b\un e\ov a\un d}-2G^{\un e\ov b\un c\ov a\un d}\big)+D_{\ov c}D^{\un b}F_{\un c}{}^{\ov a}{}_{\ov d}\big(-2G^{\ov c\ov b\un c\ov d\un a}-2G^{\ov c\ov d\un c\ov b\un a}\big)+D_{\ov c}D_{\ov d}F^{\un a\ov a}{}_{\ov e}\big(G^{\ov c\ov b\ov e\ov d\un b}+\tfrac{3}{2}G^{\ov d\ov b\ov e\ov c\un b}\big)+D_{\ov c}D_{\ov d}F^{\un a\ov b}{}_{\ov e}\big(2G^{\ov c\ov e\ov a\ov d\un b}+3G^{\ov d\ov e\ov a\ov c\un b}\big)+G^{\ov a}{}_{\ov c}{}^{\un a}{}_{\ov d\un c}\big(2D^{\ov b}D^{\un b}F^{\un c\ov c\ov d}-4D^{\ov b}D^{\un c}F^{\un b\ov c\ov d}\big)+G^{\ov b}{}_{\ov c}{}^{\un a}{}_{\ov d\un c}\big(-4D^{\ov a}D^{\un b}F^{\un c\ov c\ov d}+8D^{\ov a}D^{\un c}F^{\un b\ov c\ov d}\big)+G_{\ov c}{}^{\ov b}{}_{\un c}{}^{\ov a}{}_{\un d}\big(-2D^{\ov c}D^{\un d}F^{\un a\un b\un c}-2D^{\un a}D^{\un d}F^{\ov c\un b\un c}\big)+G^{\ov a}{}_{\un c\ov c\un d}\big(3D^{\un c}D^{\un a}D^{\un b}F^{\un d\ov b\ov c}-3D^{\un c}D^{\un a}D^{\un d}F^{\un b\ov b\ov c}\big)+G_{\ov c}{}^{\un b}{}_{\un c}\big(\tfrac{1}{4}D^{\ov c}D^{\un a}F^{\un c\ov a\ov b}-\tfrac{1}{2}D^{\ov c}D^{\un c}F^{\un a\ov a\ov b}\big)+G^{\un a\ov a\un b}{}_{\ov c\un c}\big(4D_{\un d}D^{\un c}F^{\un d\ov b\ov c}-2D_{\un d}D^{\un d}F^{\un c\ov b\ov c}\big)+G^{\un a\ov b\un b}{}_{\ov c\un c}\big(-2D_{\un d}D^{\un c}F^{\un d\ov a\ov c}+D_{\un d}D^{\un d}F^{\un c\ov a\ov c}\big)+G^{\un a\un b}{}_{\un c}\big(-\tfrac{1}{2}D_{\un d}D^{\un c}F^{\un d\ov a\ov b}+\tfrac{1}{4}D_{\un d}D^{\un d}F^{\un c\ov a\ov b}\big)+G^{\un b}{}_{\un c\un d}\big(\tfrac{7}{4}D^{\un d}D^{\un a}F^{\un c\ov a\ov b}-\tfrac{7}{8}D^{\un d}D^{\un c}F^{\un a\ov a\ov b}\big)+\tfrac{1}{2}F_{\un c\un d\un e}D_{\ov c}F^{\un a\un b\un c}D^{\un d}D^{\ov c}F^{\un e\ov a\ov b}+D^{\un a}D_{\un c}F^{\ov b\un b}{}_{\un d}G^{\ov a\un c\un d}+4D^{\un a}D_{\un c}F^{\un b\ov a}{}_{\ov c}G^{\ov b\ov c\un c}+D^{\un b}D^{\un a}F_{\un c\ov c\ov d}G^{\ov b\ov d\ov c\ov a\un c}+2D_{\un c}D^{\un c}F^{\un b\ov a}{}_{\ov c}G^{\ov c\ov b\un a}-2D_{\un c}D_{\un d}F^{\un a\un b\un c}G^{\ov b\ov a\un d}+2D_{\un c}D_{\ov c}F^{\un b\ov a\ov b}G^{\ov c\un c\un a}-3D_{\ov c}D^{\ov a}F^{\un a}{}_{\ov d\ov e}G^{\ov c\ov e\ov d\ov b\un b}\big]$\allowbreak\ 
$+G_{\ov a\ov b\ov c\un a}\big[D_{\un b}D_{\ov d}F_{\un c}{}^{\ov a\ov b}\big(F^{\ov c\un c}{}_{\un d}\{D^{\un b}F^{\ov d\un a\un d}-D^{\un d}F^{\ov d\un a\un b}\}+F^{\ov c\un b\un c}D_{\un d}F^{\ov d\un a\un d}-\tfrac{1}{2}G^{\un a\ov d\ov c\un b\un c}+2G^{\un b\ov d\ov c\un c\un a}-\tfrac{5}{2}G^{\un a\ov c\un b\ov d\un c}+4G^{\un a\ov c\un c\ov d\un b}-3G^{\un a\ov d\un b\ov c\un c}+2G^{\un a\ov d\un c\ov c\un b}+G^{\un b\ov c\un a\ov d\un c}+2G^{\un b\ov c\un c\ov d\un a}+2G^{\un b\ov d\un a\ov c\un c}-G^{\un b\ov d\un c\ov c\un a}-\tfrac{5}{2}G^{\un c\ov c\un a\ov d\un b}-2G^{\un c\ov c\un b\ov d\un a}-3G^{\un c\ov d\un a\ov c\un b}+G^{\un c\ov d\un b\ov c\un a}\big)+D_{\ov d}D_{\ov e}F_{\un b}{}^{\ov a\ov b}\big(-F^{\ov c\un b}{}_{\un c}D^{\ov d}F^{\ov e\un a\un c}+3G^{\ov d\ov c\un a\ov e\un b}-6G^{\ov d\ov c\un b\ov e\un a}-6G^{\ov d\ov e\un a\ov c\un b}+3G^{\ov d\ov e\un b\ov c\un a}-2\tilde G^{\ov e\ov c\un a\ov d\un b}+\tfrac{7}{2}G^{\un a\ov e\ov c\ov d\un b}-\tfrac{3}{2}G^{\un b\ov c\ov e\ov d\un a}+2G^{\un a\ov d\un b\ov e\ov c}+4G^{\un b\ov d\un a\ov c\ov e}\big)+D_{\un b}D^{\un a}F_{\un c}{}^{\ov c}{}_{\ov d}\big(-4G^{\ov d\ov a\un b\ov b\un c}-2G^{\ov d\ov b\un c\ov a\un b}+\tilde G^{\ov b\ov a\un b\ov d\un c}-2\tilde G^{\ov b\ov a\un c\ov d\un b}-G^{\un b\ov b\ov a\ov d\un c}+G^{\un c\ov b\ov a\ov d\un b}-G^{\un b\ov d\un c\ov b\ov a}+G^{\un c\ov d\un b\ov b\ov a}\big)+F_{\un b}\big(D_{\un c}F^{\un c\ov a}{}_{\ov d}\{-3D^{\un a}D^{\ov c}F^{\un b\ov b\ov d}+\tfrac{3}{2}D^{\un b}D^{\ov c}F^{\un a\ov b\ov d}\}+D_{\un c}F^{\un c\ov c}{}_{\ov d}\{\tfrac{3}{2}D^{\un a}D^{\ov d}F^{\un b\ov a\ov b}-\tfrac{3}{4}D^{\un b}D^{\ov d}F^{\un a\ov a\ov b}\}+\tfrac{3}{2}F_{\ov d}{}^{\un a\un b}D_{\un c}D^{\ov d}D^{\ov c}F^{\un c\ov a\ov b}+\tfrac{1}{2}F_{\ov d}{}^{\un a}{}_{\un c}D^{\un c}D^{\ov d}D^{\ov c}F^{\un b\ov a\ov b}+\tfrac{1}{2}D_{\un c}F_{\ov d}{}^{\un a\un b}D^{\ov d}D^{\ov c}F^{\un c\ov a\ov b}+\tfrac{3}{2}D_{\un c}F_{\ov d}{}^{\un a\un c}D^{\ov d}D^{\ov c}F^{\un b\ov a\ov b}\big)+G_{\ov d}{}^{\ov b\ov a}{}_{\ov e\un b}\big(D^{\ov d}D^{\un a}F^{\un b\ov c\ov e}-\tfrac{1}{2}D^{\ov d}D^{\un b}F^{\un a\ov c\ov e}+\tfrac{3}{2}D^{\ov e}D^{\un a}F^{\un b\ov c\ov d}-\tfrac{3}{4}D^{\ov e}D^{\un b}F^{\un a\ov c\ov d}+2D^{\un a}D^{\ov d}F^{\un b\ov c\ov e}+2D^{\un a}D^{\ov e}F^{\un b\ov c\ov d}-2D^{\un b}D^{\ov d}F^{\un a\ov c\ov e}-2D^{\un b}D^{\ov e}F^{\un a\ov c\ov d}\big)+F_{\ov d\un b\un c}\big(D_{\un d}D^{\ov c}F^{\un b\ov a\ov b}\{-D^{\un c}F^{\ov d\un a\un d}+D^{\un d}F^{\ov d\un a\un c}\}+\tfrac{3}{2}F_{\ov e}{}^{\un a\un c}D^{\ov d}D^{\ov e}D^{\ov c}F^{\un b\ov a\ov b}+\tfrac{3}{2}D^{\ov d}F_{\ov e}{}^{\un a\un b}D^{\ov e}D^{\ov c}F^{\un c\ov a\ov b}-D_{\un d}F^{\ov d\un a\un d}D^{\un c}D^{\ov c}F^{\un b\ov a\ov b}-D_{\un d}F^{\un d\ov c\ov d}D^{\un c}D^{\un a}F^{\un b\ov a\ov b}-D_{\ov e}F^{\ov d\un a\un c}D^{\ov e}D^{\ov c}F^{\un b\ov a\ov b}\big)+D_{\un b}D_{\un c}F^{\un a\ov c}{}_{\ov d}\big(2G^{\ov d\ov a\un b\ov b\un c}+\tilde G^{\ov b\ov a\un b\ov d\un c}+\tilde G^{\ov b\ov a\un c\ov d\un b}+\tfrac{1}{2}G^{\un b\ov b\ov a\ov d\un c}-\tfrac{1}{2}G^{\un c\ov b\ov a\ov d\un b}+\tfrac{1}{2}G^{\un b\ov d\un c\ov b\ov a}-\tfrac{1}{2}G^{\un c\ov d\un b\ov b\ov a}\big)+G^{\ov c\ov b}{}_{\un b\ov d\un c}\big(\tfrac{19}{4}D^{\un a}D^{\un b}F^{\un c\ov a\ov d}-\tfrac{19}{2}D^{\un a}D^{\un c}F^{\un b\ov a\ov d}+\tfrac{1}{2}D^{\un b}D^{\un a}F^{\un c\ov a\ov d}+3D^{\un b}D^{\un c}F^{\un a\ov a\ov d}-4D^{\un c}D^{\un a}F^{\un b\ov a\ov d}\big)+D^{\ov c}D^{\ov a}F_{\un b\ov d\ov e}\big(\tfrac{11}{4}G^{\un a\ov e\ov d\ov b\un b}-\tfrac{3}{2}G^{\un b\ov e\ov d\ov b\un a}+\tfrac{11}{4}G^{\un a\ov b\un b\ov e\ov d}-\tfrac{3}{2}G^{\un b\ov b\un a\ov e\ov d}\big)+D^{\ov c}D_{\un b}F_{\un c}{}^{\ov b}{}_{\ov d}\big(\tfrac{11}{4}G^{\un a\ov a\un b\ov d\un c}-\tfrac{11}{2}G^{\un a\ov a\un c\ov d\un b}-\tfrac{3}{2}G^{\un b\ov a\un a\ov d\un c}+3G^{\un c\ov a\un a\ov d\un b}\big)+D^{\ov c}D_{\ov d}F_{\un b}{}^{\ov b}{}_{\ov e}\big(-\tfrac{11}{2}G^{\un a\ov e\ov a\ov d\un b}+3G^{\un b\ov e\ov a\ov d\un a}-\tfrac{11}{2}G^{\un a\ov d\un b\ov e\ov a}+3G^{\un b\ov d\un a\ov e\ov a}\big)+D^{\un a}D_{\un b}F_{\un c}{}^{\ov c}{}_{\ov d}\big(4G^{\ov d\ov b\un b\ov a\un c}-2G^{\ov d\ov b\un c\ov a\un b}+\tilde G^{\ov b\ov a\un b\ov d\un c}-2\tilde G^{\ov b\ov a\un c\ov d\un b}\big)+D_{\un b}D^{\ov c}F_{\un c}{}^{\ov a\ov b}\big(-\tfrac{3}{8}G^{\un a\un b\un c}+\tfrac{7}{8}G^{\un a\un c\un b}-\tfrac{3}{8}G^{\un b\un c\un a}+\tfrac{3}{8}G^{\un c\un b\un a}\big)+D_{\un b}D^{\ov c}F_{\un c}{}^{\ov a}{}_{\ov d}\big(G^{\un a\ov b\ov d\un b\un c}+8G^{\un a\ov b\un c\ov d\un b}+6G^{\un a\ov d\un c\ov b\un b}-4G^{\un c\ov d\un a\ov b\un b}\big)+D_{\un b}D^{\un a}F_{\un c}{}^{\ov b}{}_{\ov d}\big(4G^{\ov c\ov d\un b\ov a\un c}+2G^{\un c\ov d\ov a\ov c\un b}-2G^{\un b\ov c\un c\ov d\ov a}+2G^{\un c\ov c\un b\ov d\ov a}\big)+D_{\ov d}D^{\ov c}F_{\un b}{}^{\ov a}{}_{\ov e}\big(-7G^{\un a\ov b\ov e\ov d\un b}-6G^{\un b\ov b\ov e\ov d\un a}-4G^{\un a\ov d\un b\ov b\ov e}+8G^{\un b\ov d\un a\ov b\ov e}\big)+G^{\ov b}{}_{\ov d\ov e\un b}\big(\tfrac{3}{2}D^{\ov c}D^{\un a}D^{\ov e}F^{\un b\ov a\ov d}-3D^{\ov c}D^{\un b}D^{\ov e}F^{\un a\ov a\ov d}-4D^{\un b}D^{\ov c}D^{\ov e}F^{\un a\ov a\ov d}-4D^{\un b}D^{\ov e}D^{\ov c}F^{\un a\ov a\ov d}\big)+G^{\ov c}{}_{\ov d\un b}{}^{\ov b}{}_{\un c}\big(-\tfrac{19}{2}D^{\un a}D^{\un b}F^{\un c\ov a\ov d}+\tfrac{19}{4}D^{\un a}D^{\un c}F^{\un b\ov a\ov d}-\tfrac{3}{2}D^{\un c}D^{\un a}F^{\un b\ov a\ov d}+7D^{\un c}D^{\un b}F^{\un a\ov a\ov d}\big)+G^{\ov c}{}_{\un b\un c}\big(\tfrac{1}{2}D^{\un a}D^{\un b}F^{\un c\ov a\ov b}-D^{\un a}D^{\un c}F^{\un b\ov a\ov b}-\tfrac{1}{2}D^{\un b}D^{\un a}F^{\un c\ov a\ov b}+D^{\un b}D^{\un c}F^{\un a\ov a\ov b}\big)+D^{\ov c}D_{\un b}F_{\un c}{}^{\ov a}{}_{\ov d}\big(-\tfrac{11}{2}G^{\un a\ov d\un b\ov b\un c}+\tfrac{17}{4}G^{\un a\ov d\un c\ov b\un b}-3G^{\un c\ov d\un a\ov b\un b}\big)+D_{\un b}D_{\ov d}D^{\ov c}F_{\un c}{}^{\ov a\ov b}\big(-2G^{\ov d\un b\un a\un c}+2G^{\ov d\un c\un a\un b}-\tfrac{1}{2}\tilde G^{\ov d\un a\un b\un c}\big)+G_{\ov d\ov e}{}^{\ov a}{}_{\un b}\big(-\tfrac{3}{4}D^{\ov c}D^{\un a}D^{\ov b}F^{\un b\ov d\ov e}+\tfrac{3}{2}D^{\ov c}D^{\un b}D^{\ov b}F^{\un a\ov d\ov e}+2D^{\un b}D^{\ov c}D^{\ov b}F^{\un a\ov d\ov e}\big)+G^{\ov a}{}_{\un b\un c}\big(-\tfrac{3}{4}D^{\ov c}D^{\un a}F^{\ov b\un b\un c}+\tfrac{3}{2}D^{\ov c}D^{\un b}F^{\ov b\un a\un c}+2D^{\un b}D^{\ov c}F^{\ov b\un a\un c}\big)+D^{\un a}D_{\ov d}F_{\un b}{}^{\ov a\ov b}\big(\tfrac{1}{2}G^{\ov c\ov d\un b}-G^{\ov d\ov c\un b}\big)+D_{\un b}D^{\ov c}F_{\un c}{}^{\ov b}{}_{\ov d}\big(5G^{\un a\ov a\un b\ov d\un c}+6G^{\un a\ov d\un b\ov a\un c}\big)+D_{\un b}D_{\ov d}F^{\un a\ov a\ov b}\big(\tfrac{1}{2}G^{\ov c\ov d\un b}+\tfrac{1}{2}G^{\ov d\ov c\un b}\big)+D_{\un b}D_{\ov d}F^{\un b\ov a\ov b}\big(-2G^{\ov c\ov d\un a}+G^{\ov d\ov c\un a}\big)+D_{\ov d}D^{\ov c}F_{\un b}{}^{\ov a\ov b}\big(-\tfrac{1}{2}F^{\un b}{}_{\un c\un d}D^{\un c}F^{\ov d\un a\un d}+\tfrac{5}{8}G^{\ov d\un b\un a}\big)+G^{\ov c\ov b}{}_{\ov d\ov e\un b}\big(\tfrac{19}{2}D^{\un a}D^{\ov e}F^{\un b\ov a\ov d}-3D^{\un b}D^{\ov e}F^{\un a\ov a\ov d}\big)+G^{\ov c}{}_{\ov d\ov e}{}^{\ov a}{}_{\un b}\big(-\tfrac{11}{4}D^{\un a}D^{\ov b}F^{\un b\ov d\ov e}-\tfrac{1}{2}D^{\un b}D^{\ov b}F^{\un a\ov d\ov e}\big)+G_{\ov d}{}^{\ov b}{}_{\un b}{}^{\ov a}{}_{\un c}\big(\tfrac{3}{2}D^{\ov c}D^{\un a}F^{\ov d\un b\un c}-3D^{\ov c}D^{\un b}F^{\ov d\un a\un c}\big)-\tfrac{1}{2}F_{\ov d}{}^{\un a}{}_{\un b}D_{\un c}F^{\un c\ov c\ov d}D_{\un d}D^{\un d}F^{\un b\ov a\ov b}+4D^{\ov a}D^{\ov c}F_{\un b\ov d\ov e}G^{\ov b\ov e\un a\ov d\un b}-8D^{\ov b}D^{\ov c}F_{\un b\ov d\ov e}G^{\ov a\ov d\un b\ov e\un a}-\tfrac{3}{4}D^{\ov c}D^{\un a}F_{\un b\ov d\ov e}G^{\ov a\ov e\ov d\ov b\un b}-2D^{\un a}D^{\ov c}F^{\ov a}{}_{\un b\un c}G^{\ov b\un c\un b}-2D^{\un a}D^{\ov c}F_{\un b}{}^{\ov a}{}_{\ov d}G^{\ov d\ov b\un b}+2D^{\un a}D^{\ov c}F_{\un b\ov d\ov e}G^{\ov b\ov e\ov d\ov a\un b}-2D_{\un b}D^{\ov a}F^{\un a}{}_{\ov d\ov e}G^{\ov b\ov e\ov d\ov c\un b}+D_{\un b}D^{\ov c}F^{\un a\ov a}{}_{\ov d}G^{\ov b\ov d\un b}-D_{\un b}D^{\ov c}F^{\un a\ov b}{}_{\ov d}G^{\ov d\ov a\un b}+3D_{\ov d}D^{\un a}F_{\un b}{}^{\ov b}{}_{\ov e}G^{\ov c\ov e\ov a\ov d\un b}+2D^{\un a}D^{\ov c}D^{\ov a}F_{\un b\ov d\ov e}G^{\ov d\ov e\ov b\un b}\big]$\allowbreak\ 
$+G_{\un a\ov a\un b\ov b\un c}\big[D_{\ov c}F^{\un b\un c}{}_{\un d}\big(-14G^{\ov c\ov a\un a\ov b\un d}+6G^{\ov c\ov a\un d\ov b\un a}-8G^{\ov c\ov b\un d\ov a\un a}-4\tilde G^{\ov a\ov b\un a\ov c\un d}+4\tilde G^{\ov a\ov b\un d\ov c\un a}+2G^{\un a\ov a\ov b\ov c\un d}-2G^{\un d\ov a\ov b\ov c\un a}+2G^{\un a\ov c\un d\ov a\ov b}-2G^{\un d\ov c\un a\ov a\ov b}\big)+F_{\ov c}{}^{\un a\un b}\big(F_{\un d}\{3D^{\ov c}D^{\un c}F^{\un d\ov a\ov b}-\tfrac{3}{2}D^{\ov c}D^{\un d}F^{\un c\ov a\ov b}+3D^{\un c}D^{\ov c}F^{\un d\ov a\ov b}-\tfrac{3}{2}D^{\un d}D^{\ov c}F^{\un c\ov a\ov b}\}+F^{\ov c}{}_{\un d\un e}\{-4D^{\un e}D^{\un c}F^{\un d\ov a\ov b}+D^{\un e}D^{\un d}F^{\un c\ov a\ov b}\}-2F^{\ov c\un c}{}_{\un d}D_{\un e}D^{\un d}F^{\un e\ov a\ov b}+4F^{\un c}{}_{\un d\un e}D^{\un d}D^{\ov c}F^{\un e\ov a\ov b}\big)+D^{\un c}F_{\ov c}{}^{\un b}{}_{\un d}\big(12G^{\ov c\ov b\un d\ov a\un a}+4\tilde G^{\ov a\ov b\un a\ov c\un d}-8\tilde G^{\ov a\ov b\un d\ov c\un a}-2G^{\un a\ov a\ov b\ov c\un d}+2G^{\un d\ov a\ov b\ov c\un a}-2G^{\un a\ov c\un d\ov a\ov b}+2G^{\un d\ov c\un a\ov a\ov b}\big)+D^{\un a}D_{\ov c}F_{\un d}{}^{\ov a\ov b}\big(\tfrac{1}{2}F^{\ov c\un c\un d}F^{\un b}+4G^{\ov c\un b\un c\un d}-4G^{\ov c\un c\un b\un d}+4G^{\ov c\un d\un b\un c}-6\tilde G^{\ov c\un b\un c\un d}+4\tilde G^{\ov c\un c\un b\un d}+2\tilde G^{\ov c\un d\un b\un c}\big)+D_{\un d}F_{\ov c}{}^{\un c\un d}\big(-2G^{\ov c\ov b\un a\ov a\un b}+4G^{\ov c\ov b\un b\ov a\un a}+2\tilde G^{\ov a\ov b\un a\ov c\un b}+\tilde G^{\ov b\ov a\un b\ov c\un a}-2G^{\un b\ov b\ov a\ov c\un a}+2G^{\un a\ov c\un b\ov b\ov a}\big)+D_{\un d}D_{\ov c}F^{\un a\ov a\ov b}\big(-10G^{\ov c\un b\un c\un d}+4G^{\ov c\un c\un b\un d}-10G^{\ov c\un d\un b\un c}+3\tilde G^{\ov c\un b\un c\un d}-4\tilde G^{\ov c\un c\un b\un d}-2\tilde G^{\ov c\un d\un b\un c}\big)+D_{\un d}D_{\ov c}F^{\un d\ov a\ov b}\big(-2G^{\ov c\un a\un b\un c}+2G^{\ov c\un b\un a\un c}-4G^{\ov c\un c\un a\un b}-2\tilde G^{\ov c\un a\un b\un c}-2\tilde G^{\ov c\un b\un a\un c}+2\tilde G^{\ov c\un c\un a\un b}\big)+G^{\un a}{}_{\un d}\big(-\tfrac{1}{2}D^{\un b}D^{\un c}F^{\un d\ov a\ov b}-\tfrac{5}{4}D^{\un b}D^{\un d}F^{\un c\ov a\ov b}-D^{\un c}D^{\un b}F^{\un d\ov a\ov b}+2D^{\un c}D^{\un d}F^{\un b\ov a\ov b}-D^{\un d}D^{\un b}F^{\un c\ov a\ov b}+2D^{\un d}D^{\un c}F^{\un b\ov a\ov b}\big)+G^{\un b}{}_{\un d}\big(D^{\un a}D^{\un c}F^{\un d\ov a\ov b}-\tfrac{1}{8}D^{\un a}D^{\un d}F^{\un c\ov a\ov b}+\tfrac{1}{4}D^{\un c}D^{\un a}F^{\un d\ov a\ov b}-\tfrac{1}{2}D^{\un c}D^{\un d}F^{\un a\ov a\ov b}+\tfrac{3}{4}D^{\un d}D^{\un a}F^{\un c\ov a\ov b}-\tfrac{3}{2}D^{\un d}D^{\un c}F^{\un a\ov a\ov b}\big)+D_{\un d}D_{\ov c}F^{\un b\ov a\ov b}\big(\tfrac{1}{2}F^{\ov c\un a\un c}F^{\un d}+6G^{\ov c\un a\un c\un d}+14G^{\ov c\un d\un a\un c}+\tfrac{3}{2}\tilde G^{\ov c\un c\un a\un d}\big)+D_{\ov c}D^{\un b}F_{\un d}{}^{\ov a\ov b}\big(-F^{\ov c\un a\un c}F^{\un d}-4G^{\ov c\un a\un c\un d}-4G^{\ov c\un d\un a\un c}-\tilde G^{\ov c\un c\un a\un d}\big)+D_{\ov c}D_{\un d}F^{\un b\ov a\ov b}\big(\tfrac{1}{2}F^{\ov c\un a\un c}F^{\un d}+2G^{\ov c\un a\un c\un d}+2G^{\ov c\un d\un a\un c}+\tfrac{1}{2}\tilde G^{\ov c\un c\un a\un d}\big)+G_{\ov c}{}^{\un a\un b}{}_{\un d}\big(-4D^{\ov c}D^{\un c}F^{\un d\ov a\ov b}+2D^{\ov c}D^{\un d}F^{\un c\ov a\ov b}-8D^{\un c}D^{\ov c}F^{\un d\ov a\ov b}+5D^{\un d}D^{\ov c}F^{\un c\ov a\ov b}\big)+\tilde G_{\ov c}{}^{\un b\un a}{}_{\un d}\big(-D^{\ov c}D^{\un c}F^{\un d\ov a\ov b}+\tfrac{1}{2}D^{\ov c}D^{\un d}F^{\un c\ov a\ov b}-D^{\un c}D^{\ov c}F^{\un d\ov a\ov b}+\tfrac{1}{2}D^{\un d}D^{\ov c}F^{\un c\ov a\ov b}\big)+G^{\un c}{}_{\un d}\big(-\tfrac{5}{8}D^{\un a}D^{\un b}F^{\un d\ov a\ov b}+D^{\un a}D^{\un d}F^{\un b\ov a\ov b}+\tfrac{5}{8}D^{\un b}D^{\un a}F^{\un d\ov a\ov b}-D^{\un b}D^{\un d}F^{\un a\ov a\ov b}\big)+F_{\ov c}{}^{\un c}{}_{\un d}\big(F^{\ov c\un d}{}_{\un e}\{-D^{\un a}D^{\un b}F^{\un e\ov a\ov b}+D^{\un b}D^{\un a}F^{\un e\ov a\ov b}\}-2F^{\ov c\un a}{}_{\un e}D^{\un b}D^{\un d}F^{\un e\ov a\ov b}\big)+D^{\un a}F^{\un b}{}_{\un d\un e}\big(-2G^{\un c\ov a\un d\ov b\un e}+4G^{\un c\ov b\un d\ov a\un e}-G^{\un d\ov b\un c\ov a\un e}\big)+D^{\un b}F^{\un a}{}_{\un d\un e}\big(2G^{\un c\ov a\un d\ov b\un e}-4G^{\un c\ov b\un d\ov a\un e}+G^{\un d\ov b\un c\ov a\un e}\big)+D^{\un b}D_{\ov c}F_{\un d}{}^{\ov a\ov b}\big(-6G^{\ov c\un a\un c\un d}-11G^{\ov c\un d\un a\un c}-3\tilde G^{\ov c\un c\un a\un d}\big)+G^{\un b\ov a}{}_{\un d}{}^{\ov b}{}_{\un e}\big(6D^{\un a}F^{\un c\un d\un e}+2D^{\un c}F^{\un a\un d\un e}+8D^{\un d}F^{\un a\un c\un e}\big)+D_{\un d}F^{\un a\un b\un c}\big(2G^{\ov a\ov b\un d}-2G^{\ov b\ov a\un d}\big)+D_{\un d}F^{\un b\un c\un d}\big(2G^{\ov a\ov b\un a}-4G^{\ov b\ov a\un a}\big)+D_{\ov c}F^{\un a\un c}{}_{\un d}\big(8G^{\ov c\ov a\un b\ov b\un d}+G^{\ov c\ov b\un d\ov a\un b}\big)+G_{\ov c\un d}{}^{\un a\un b}\big(D^{\un c}D^{\ov c}F^{\un d\ov a\ov b}+D^{\un d}D^{\ov c}F^{\un c\ov a\ov b}\big)+G^{\un a\ov a}{}_{\un d}{}^{\ov b}{}_{\un e}\big(-2D^{\un c}F^{\un b\un d\un e}-4D^{\un d}F^{\un b\un c\un e}\big)+G^{\un a\un b}\big(-\tfrac{1}{2}D_{\un d}D^{\un c}F^{\un d\ov a\ov b}+\tfrac{1}{4}D_{\un d}D^{\un d}F^{\un c\ov a\ov b}\big)-2D^{\un a}F^{\un b\un c}{}_{\un d}G^{\ov a\ov b\un d}-6D^{\un a}F^{\un c}{}_{\un d\un e}G^{\un d\ov a\un b\ov b\un e}+2D^{\un c}F^{\un a}{}_{\un d\un e}G^{\un b\ov b\un e\ov a\un d}-2D^{\un c}F_{\ov c}{}^{\un a}{}_{\un d}G^{\ov c\ov b\un d\ov a\un b}+D_{\un d}F^{\un a\un c\un d}G^{\ov b\ov a\un b}-2D_{\un d}F^{\un d\ov a}{}_{\ov c}G^{\un c\ov b\ov c\un a\un b}-3D_{\ov c}F_{\ov d}{}^{\un a\un c}G^{\ov d\ov a\ov b\ov c\un b}-2D_{\ov c}F_{\ov d}{}^{\un b\un c}G^{\ov c\ov b\ov a\ov d\un a}\big]$\allowbreak\ 
$+G_{\ov a\ov b\un a\ov c\un b}\big[F_{\un c}\big(F^{\un a}\{4D^{\ov a}D^{\un b}F^{\un c\ov b\ov c}-2D^{\ov a}D^{\un c}F^{\un b\ov b\ov c}+4D^{\un b}D^{\ov a}F^{\un c\ov b\ov c}-2D^{\un c}D^{\ov a}F^{\un b\ov b\ov c}\}+F^{\ov a\un c}{}_{\un d}\{2D^{\un a}D^{\un b}F^{\un d\ov b\ov c}-\tfrac{1}{2}D^{\un a}D^{\un d}F^{\un b\ov b\ov c}-D^{\un b}D^{\un a}F^{\un d\ov b\ov c}\}+F^{\ov a\un b}{}_{\un d}\{2D^{\un d}D^{\un a}F^{\un c\ov b\ov c}-D^{\un d}D^{\un c}F^{\un a\ov b\ov c}\}+F^{\un b}\{-4D^{\un a}D^{\ov a}F^{\un c\ov b\ov c}+2D^{\un c}D^{\ov a}F^{\un a\ov b\ov c}\}+\tfrac{1}{2}F^{\ov a\un a}{}_{\un d}D^{\un b}D^{\un c}F^{\un d\ov b\ov c}-6F^{\un a\un b\un c}D_{\un d}D^{\ov a}F^{\un d\ov b\ov c}-2F^{\un a\un b}{}_{\un d}D^{\un d}D^{\ov a}F^{\un c\ov b\ov c}-F^{\un a\un c}{}_{\un d}D^{\un b}D^{\ov a}F^{\un d\ov b\ov c}+2F^{\un b\un c}{}_{\un d}D^{\un a}D^{\ov a}F^{\un d\ov b\ov c}\big)+D^{\ov a}F_{\ov d}{}^{\un b}{}_{\un c}\big(-7G^{\ov d\ov c\un c\ov b\un a}+12\tilde G^{\ov b\ov c\un c\ov d\un a}+6\tilde G^{\ov c\ov b\un a\ov d\un c}-9G^{\un a\ov c\ov b\ov d\un c}+7G^{\un a\ov d\un c\ov b\ov c}+12G^{\un c\ov d\un a\ov c\ov b}\big)+D_{\ov d}F^{\ov a\un b}{}_{\un c}\big(-7G^{\ov d\ov c\un c\ov b\un a}-4\tilde G^{\ov b\ov c\un a\ov d\un c}+8\tilde G^{\ov b\ov c\un c\ov d\un a}-10G^{\un a\ov c\ov b\ov d\un c}+4G^{\un a\ov d\un c\ov b\ov c}-8G^{\un c\ov d\un a\ov b\ov c}\big)+D^{\ov a}D_{\ov d}F_{\un c}{}^{\ov b\ov c}\big(-12G^{\ov d\un a\un b\un c}+12G^{\ov d\un b\un a\un c}-12G^{\ov d\un c\un a\un b}+14\tilde G^{\ov d\un a\un b\un c}-12\tilde G^{\ov d\un b\un a\un c}-2\tilde G^{\ov d\un c\un a\un b}\big)+D_{\ov d}D^{\ov a}F_{\un c}{}^{\ov b\ov c}\big(-8G^{\ov d\un a\un b\un c}+8G^{\ov d\un b\un a\un c}-8G^{\ov d\un c\un a\un b}+14\tilde G^{\ov d\un a\un b\un c}-11\tilde G^{\ov d\un b\un a\un c}-6\tilde G^{\ov d\un c\un a\un b}\big)+D_{\un c}F^{\un a\un b}{}_{\un d}\big(2G^{\ov a\ov b\un c\ov c\un d}+4G^{\un c\ov b\ov c\ov a\un d}-4G^{\un d\ov b\ov c\ov a\un c}+4G^{\un c\ov a\un d\ov b\ov c}-4G^{\un d\ov a\un c\ov b\ov c}\big)+D_{\un c}D^{\ov a}F_{\un d}{}^{\ov b\ov c}\big(2F^{\un a\un b}{}_{\un e}F^{\un c\un d\un e}-3F^{\un a\un c\un d}F^{\un b}+2F^{\un a\un c}{}_{\un e}F^{\un b\un d\un e}-F^{\un a\un d}{}_{\un e}F^{\un b\un c\un e}+6F^{\un b\un c\un d}F^{\un a}\big)+D_{\un c}D^{\un a}F_{\un d}{}^{\ov b\ov c}\big(-3F^{\ov a\un c\un d}F^{\un b}-8G^{\ov a\un c\un b\un d}+8G^{\ov a\un d\un b\un c}-2\tilde G^{\ov a\un b\un c\un d}-\tilde G^{\ov a\un d\un b\un c}\big)+G^{\un a}{}_{\un c}\big(-D^{\ov a}D^{\un b}F^{\un c\ov b\ov c}+\tfrac{7}{8}D^{\ov a}D^{\un c}F^{\un b\ov b\ov c}-2D^{\un b}D^{\ov a}F^{\un c\ov b\ov c}+2D^{\un c}D^{\ov a}F^{\un b\ov b\ov c}\big)+G^{\un b}{}_{\un c}\big(\tfrac{5}{8}D^{\ov a}D^{\un a}F^{\un c\ov b\ov c}-D^{\ov a}D^{\un c}F^{\un a\ov b\ov c}+2D^{\un a}D^{\ov a}F^{\un c\ov b\ov c}-2D^{\un c}D^{\ov a}F^{\un a\ov b\ov c}\big)+F^{\ov a\un b}{}_{\un c}\big(F^{\un a}{}_{\un d\un e}D^{\un d}D^{\un c}F^{\un e\ov b\ov c}+4F_{\ov d}{}^{\un c}{}_{\un d}D^{\un d}D^{\ov d}F^{\un a\ov b\ov c}-3D_{\un d}D^{\un c}F^{\un d\ov b\ov c}F^{\un a}\big)+D_{\un c}D^{\un b}F_{\un d}{}^{\ov b\ov c}\big(6F^{\ov a\un c\un d}F^{\un a}+8G^{\ov a\un c\un a\un d}+2\tilde G^{\ov a\un d\un a\un c}\big)+D_{\un c}D_{\un d}F^{\un b\ov b\ov c}\big(-\tfrac{3}{2}F^{\ov a\un c\un d}F^{\un a}-2G^{\ov a\un c\un a\un d}-\tfrac{1}{2}\tilde G^{\ov a\un d\un a\un c}\big)+G^{\ov a}{}_{\un c}{}^{\un b}{}_{\un d}\big(-4D^{\un a}D^{\un c}F^{\un d\ov b\ov c}+4D^{\un a}D^{\un d}F^{\un c\ov b\ov c}-4D^{\un d}D^{\un c}F^{\un a\ov b\ov c}\big)+F^{\ov a\un a}{}_{\un c}\big(-\tfrac{1}{2}F^{\un b}{}_{\un d\un e}D^{\un d}D^{\un e}F^{\un c\ov b\ov c}+\tfrac{3}{2}D_{\un d}D^{\un d}F^{\un c\ov b\ov c}F^{\un b}\big)+D^{\un b}F_{\ov d}{}^{\un a}{}_{\un c}\big(10G^{\ov a\ov b\ov c\ov d\un c}+11G^{\ov d\ov b\ov c\ov a\un c}\big)+D_{\un c}F^{\un c\ov a}{}_{\ov d}\big(G^{\un a\ov d\un b\ov c\ov b}+2G^{\un b\ov d\un a\ov b\ov c}\big)+D_{\un c}F^{\un c\ov b}{}_{\ov d}\big(2G^{\un b\ov d\ov c\ov a\un a}+2G^{\un b\ov a\un a\ov d\ov c}\big)+D_{\ov d}F^{\un a\un b}{}_{\un c}\big(-8G^{\ov a\ov b\ov c\ov d\un c}-7G^{\ov d\ov b\ov c\ov a\un c}\big)+F_{\ov d}{}^{\un b}{}_{\un c}F^{\ov d\un c}{}_{\un d}D^{\ov a}D^{\un a}F^{\un d\ov b\ov c}+3D^{\ov a}F^{\ov b\un a}{}_{\un c}G^{\ov c\un b\un c}-6D^{\ov a}F^{\ov b\un b}{}_{\un c}G^{\ov c\un a\un c}-6D^{\ov a}F^{\ov c\un a}{}_{\un c}G^{\ov b\un b\un c}+3D^{\ov a}F^{\ov c\un b}{}_{\un c}G^{\ov b\un a\un c}+4D^{\un a}F^{\un b}{}_{\un c\un d}\tilde G^{\ov c\ov b\un d\ov a\un c}+6D^{\un b}F^{\un a}{}_{\un c\un d}G^{\ov a\ov b\un c\ov c\un d}-3D_{\un c}F^{\ov a\un b\un c}G^{\ov c\ov b\un a}+4D^{\un b}D_{\un c}F_{\un d}{}^{\ov b\ov c}G^{\ov a\un c\un a\un d}+D_{\un c}D_{\un d}F^{\un a\ov b\ov c}\tilde G^{\ov a\un b\un c\un d}\big]$\allowbreak\ 
$+F_{\ov a\un a\un b}\big[F_{\un c}\big(D^{\ov a}D_{\ov b}F^{\un c}{}_{\ov c\ov d}\{-\tfrac{3}{2}G^{\un b\ov d\ov c\ov b\un a}-\tfrac{3}{2}G^{\un b\ov b\un a\ov d\ov c}\}+D^{\un b}D_{\ov b}F^{\un a}{}_{\ov c\ov d}\{-3G^{\ov a\ov d\ov c\ov b\un c}-3G^{\ov b\ov d\ov c\ov a\un c}\}+G_{\ov b}{}^{\un c\un a}\{\tfrac{3}{2}D_{\un d}D^{\un b}F^{\un d\ov a\ov b}-\tfrac{3}{4}D_{\un d}D^{\un d}F^{\un b\ov a\ov b}\}+G_{\ov b\un d}{}^{\un a}\{\tfrac{1}{4}D^{\un b}D^{\un c}F^{\un d\ov a\ov b}-\tfrac{1}{2}D^{\un b}D^{\un d}F^{\un c\ov a\ov b}\}-\tfrac{1}{4}D_{\un d}D^{\un c}F^{\un a}{}_{\ov b\ov c}\tilde G^{\ov c\ov b\un d\ov a\un b}-\tfrac{3}{4}D_{\un d}D^{\un d}F^{\un a}{}_{\ov b\ov c}\tilde G^{\ov c\ov b\un c\ov a\un b}\big)+G^{\un a}{}_{\un c}\big(D_{\ov b}F_{\ov c}{}^{\un c}{}_{\un d}\{-D^{\ov b}D^{\un b}F^{\un d\ov a\ov c}+\tfrac{1}{2}D^{\ov b}D^{\un d}F^{\un b\ov a\ov c}+2D^{\un d}D^{\ov b}F^{\un b\ov a\ov c}\}+D_{\un d}F^{\un d\ov a}{}_{\ov b}\{D_{\un e}D^{\un b}F^{\ov b\un c\un e}+\tfrac{1}{2}D_{\un e}D^{\un e}F^{\ov b\un b\un c}\}+D_{\un d}F_{\ov b}{}^{\un c\un d}\{-D_{\un e}D^{\un b}F^{\un e\ov a\ov b}+\tfrac{1}{2}D_{\un e}D^{\un e}F^{\un b\ov a\ov b}\}\big)+F_{\ov b\un c\un d}\big(D^{\un b}D^{\ov a}F^{\un c}{}_{\ov c\ov d}\{G^{\un d\ov d\ov c\ov b\un a}+G^{\un d\ov b\un a\ov d\ov c}\}+D^{\un d}D^{\ov a}F^{\un c}{}_{\ov c\ov d}\{G^{\un b\ov d\ov c\ov b\un a}+G^{\un b\ov b\un a\ov d\ov c}\}+G^{\un b\un a\un c}\{D_{\un e}D^{\un d}F^{\un e\ov a\ov b}-\tfrac{1}{2}D_{\un e}D^{\un e}F^{\un d\ov a\ov b}\}\big)+F^{\ov a}{}_{\un c\un d}\big(D^{\un b}D_{\ov b}F^{\un c}{}_{\ov c\ov d}\{G^{\un d\ov d\ov c\ov b\un a}+G^{\un d\ov b\un a\ov d\ov c}\}+D^{\un d}D_{\ov b}F^{\un c}{}_{\ov c\ov d}\{G^{\un b\ov d\ov c\ov b\un a}+G^{\un b\ov b\un a\ov d\ov c}\}-2D^{\un b}D^{\un d}F^{\un a}{}_{\ov b\ov c}G^{\ov c\ov b\un c}\big)+D_{\ov b}F_{\ov c}{}^{\un b}{}_{\un c}\big(-\tfrac{3}{2}D^{\ov a}F^{\ov b\un a}{}_{\un d}G^{\ov c\un d\un c}-\tfrac{5}{2}D^{\ov a}F^{\ov c\un a}{}_{\un d}G^{\ov b\un d\un c}-\tfrac{5}{2}D^{\ov b}F^{\ov c\un a}{}_{\un d}G^{\ov a\un d\un c}-\tfrac{3}{2}D^{\ov a}D^{\ov b}F^{\ov c\un a}{}_{\un d}G^{\un c\un d}\big)+D^{\ov a}D_{\ov b}F_{\un c\ov c\ov d}\big(F_{\ov e}{}^{\un a\un c}\{3G^{\ov b\ov d\ov c\ov e\un b}+\tfrac{9}{2}G^{\ov e\ov d\ov c\ov b\un b}\}+F^{\un b}\{-\tfrac{1}{2}G^{\un c\ov d\ov c\ov b\un a}-\tfrac{1}{2}G^{\un c\ov b\un a\ov d\ov c}\}\big)+F^{\ov a\un b}{}_{\un c}\big(D_{\un d}D_{\ov b}F^{\un c}{}_{\ov c\ov d}\{G^{\un d\ov d\ov c\ov b\un a}+G^{\un d\ov b\un a\ov d\ov c}\}-D_{\un d}D^{\un d}F^{\un a}{}_{\ov b\ov c}G^{\ov c\ov b\un c}\big)+F_{\un c\un d\un e}\big(G_{\ov b}{}^{\un c\un a}\{-\tfrac{1}{2}D^{\un d}D^{\un b}F^{\un e\ov a\ov b}+\tfrac{1}{4}D^{\un d}D^{\un e}F^{\un b\ov a\ov b}\}+\tfrac{1}{4}D^{\un d}D^{\un e}F^{\un a}{}_{\ov b\ov c}\tilde G^{\ov c\ov b\un c\ov a\un b}\big)+F_{\ov b}{}^{\un b}{}_{\un c}\big(D_{\un d}D^{\ov a}F^{\un c}{}_{\ov c\ov d}\{G^{\un d\ov d\ov c\ov b\un a}+G^{\un d\ov b\un a\ov d\ov c}\}-D_{\ov c}D^{\ov a}F^{\un c}{}_{\ov d\ov e}G^{\ov c\ov e\ov d\ov b\un a}\big)+D_{\un c}F^{\un c\ov a}{}_{\ov b}\big(G_{\un d\un e}{}^{\un a}\{-D^{\un b}F^{\ov b\un d\un e}+D^{\un d}F^{\ov b\un b\un e}\}+D_{\un d}F^{\ov b}{}_{\un e}{}^{\un d}G^{\un b\un e\un a}\big)+F^{\ov a\un a}{}_{\un c}D_{\ov b}D_{\ov c}F^{\un c}{}_{\ov d\ov e}\{3G^{\ov b\ov e\ov d\ov c\un b}+2G^{\ov c\ov e\ov d\ov b\un b}\}+D_{\ov b}F_{\ov c}{}^{\un a}{}_{\un c}\big(D^{\ov b}F^{\ov a\un b}{}_{\un d}G^{\ov c\un d\un c}+D^{\ov b}D^{\ov a}F^{\ov c\un b}{}_{\un d}G^{\un c\un d}\big)+D_{\un c}D_{\ov b}F^{\un a}{}_{\ov c\ov d}F^{\un b}\{-G^{\ov a\ov d\ov c\ov b\un c}-G^{\ov b\ov d\ov c\ov a\un c}\}-2F_{\ov b}{}^{\un a}{}_{\un c}D_{\un d}D^{\ov a}F^{\un b\ov b}{}_{\ov c}G^{\ov c\un d\un c}\big]$\allowbreak\ 
$+G_{\ov a\un a\un b}\big[D_{\ov b}F_{\ov c}{}^{\un b}{}_{\un c}\big(4\tilde G^{\ov a\ov c\un c\ov b\un a}+2\tilde G^{\ov c\ov a\un a\ov b\un c}-\tfrac{7}{2}G^{\un a\ov c\ov a\ov b\un c}+\tfrac{3}{2}G^{\un c\ov a\ov c\ov b\un a}-2G^{\un c\ov b\ov a\ov c\un a}-2G^{\un a\ov b\un c\ov c\ov a}-4G^{\un c\ov b\un a\ov a\ov c}-2G^{\un c\ov c\un a\ov a\ov b}\big)+G_{\ov b\un c}{}^{\un a}{}_{\un d}\big(D^{\ov a}D^{\un c}F^{\ov b\un b\un d}-\tfrac{1}{2}D^{\ov a}D^{\un d}F^{\ov b\un b\un c}+2D^{\un c}D^{\ov a}F^{\ov b\un b\un d}+2D^{\un c}D^{\ov b}F^{\ov a\un b\un d}-2D^{\un d}D^{\ov a}F^{\ov b\un b\un c}-2D^{\un d}D^{\ov b}F^{\ov a\un b\un c}\big)+G_{\ov b\un c}{}^{\un b}{}_{\un d}\big(-2D^{\un a}D^{\un c}F^{\un d\ov a\ov b}+D^{\un a}D^{\un d}F^{\un c\ov a\ov b}-2D^{\un c}D^{\un a}F^{\un d\ov a\ov b}+D^{\un c}D^{\un d}F^{\un a\ov a\ov b}+D^{\un d}D^{\un a}F^{\un c\ov a\ov b}+D^{\un d}D^{\un c}F^{\un a\ov a\ov b}\big)+D^{\ov a}F_{\ov b}{}^{\un b}{}_{\un c}\big(\tfrac{1}{2}F^{\un c}{}_{\un d\un e}D^{\un d}F^{\ov b\un a\un e}-\tfrac{1}{2}D^{\un c}F^{\ov b\un a}{}_{\un d}F^{\un d}-\tfrac{3}{2}D_{\un d}F^{\ov b\un a\un d}F^{\un c}-\tfrac{1}{4}G^{\ov b\un c\un a}\big)+D_{\un c}F^{\un c}{}_{\ov b\ov c}\big(-G^{\un a\ov a\ov b\ov c\un b}+\tfrac{1}{4}G^{\un a\ov c\ov b\ov a\un b}+\tfrac{3}{8}G^{\un a\ov a\un b\ov c\ov b}\big)+D_{\ov b}F^{\ov a\un b}{}_{\un c}\big(\tfrac{1}{2}F^{\un c}{}_{\un d\un e}D^{\un d}F^{\ov b\un a\un e}-\tfrac{1}{2}D^{\un c}F^{\ov b\un a}{}_{\un d}F^{\un d}-\tfrac{3}{2}D_{\un d}F^{\ov b\un a\un d}F^{\un c}\big)+D^{\ov a}F^{\un b}{}_{\un c\un d}\big(-\tfrac{1}{2}G^{\un a\un c\un d}+\tfrac{1}{4}G^{\un c\un a\un d}\big)+D_{\un c}F_{\ov b}{}^{\un b\un c}\big(2G^{\ov a\ov b\un a}-G^{\ov b\ov a\un a}\big)+\tilde G_{\ov b}{}^{\un a}{}_{\un c\un d}\big(\tfrac{1}{2}D^{\un c}D^{\ov a}F^{\ov b\un b\un d}+\tfrac{1}{2}D^{\un c}D^{\ov b}F^{\ov a\un b\un d}\big)+\tilde G_{\ov b}{}^{\un b}{}_{\un c\un d}\big(-\tfrac{1}{2}D^{\un c}D^{\un a}F^{\un d\ov a\ov b}+\tfrac{1}{4}D^{\un c}D^{\un d}F^{\un a\ov a\ov b}\big)+\tfrac{5}{8}D^{\ov a}F_{\ov b}{}^{\un a}{}_{\un c}G^{\ov b\un b\un c}+D^{\un a}F^{\un b}{}_{\un c\un d}G^{\ov a\un c\un d}-\tfrac{1}{4}D_{\un c}F^{\ov a}{}_{\un d}{}^{\un c}G^{\un a\un b\un d}\big]$\allowbreak\ 
$+\tilde G_{\ov a\ov b\un a\ov c\un b}\big[F_{\un c}\big(F^{\un a}\{2D^{\un b}D^{\ov c}F^{\un c\ov a\ov b}-D^{\un c}D^{\ov c}F^{\un b\ov a\ov b}\}+F^{\un b}\{-2D^{\un a}D^{\ov c}F^{\un c\ov a\ov b}+D^{\un c}D^{\ov c}F^{\un a\ov a\ov b}\}-\tfrac{3}{2}F^{\un a\un b\un c}D_{\un d}D^{\ov c}F^{\un d\ov a\ov b}-\tfrac{1}{2}F^{\un a\un b}{}_{\un d}D^{\un d}D^{\ov c}F^{\un c\ov a\ov b}-\tfrac{1}{2}F^{\un a\un c}{}_{\un d}D^{\un b}D^{\ov c}F^{\un d\ov a\ov b}+\tfrac{1}{2}F^{\un b\un c}{}_{\un d}D^{\un a}D^{\ov c}F^{\un d\ov a\ov b}\big)+D_{\ov d}D^{\ov c}F_{\un c}{}^{\ov a\ov b}\big(-4G^{\ov d\un a\un b\un c}+4G^{\ov d\un b\un a\un c}-4G^{\ov d\un c\un a\un b}+\tfrac{11}{2}\tilde G^{\ov d\un a\un b\un c}-\tfrac{11}{2}\tilde G^{\ov d\un b\un a\un c}-\tfrac{3}{2}\tilde G^{\ov d\un c\un a\un b}\big)+D_{\un c}D^{\ov c}F_{\un d}{}^{\ov a\ov b}\big(\tfrac{1}{2}F^{\un a\un b}{}_{\un e}F^{\un c\un d\un e}-\tfrac{3}{2}F^{\un a\un c\un d}F^{\un b}+\tfrac{1}{2}F^{\un a\un c}{}_{\un e}F^{\un b\un d\un e}-\tfrac{1}{2}F^{\un a\un d}{}_{\un e}F^{\un b\un c\un e}+\tfrac{3}{2}F^{\un b\un c\un d}F^{\un a}\big)+D_{\un c}F^{\un a\un b}{}_{\un d}\big(-G^{\un c\ov c\un d\ov b\ov a}+G^{\un d\ov c\un c\ov b\ov a}\big)+D_{\un c}F^{\un c\ov a}{}_{\ov d}\big(G^{\un a\ov b\ov d\ov c\un b}+G^{\un a\ov c\un b\ov b\ov d}\big)+D^{\ov c}D_{\ov d}F_{\un c}{}^{\ov a\ov b}\big(4G^{\ov d\un b\un a\un c}+4\tilde G^{\ov d\un a\un b\un c}\big)+D_{\un c}D^{\un b}F_{\un d}{}^{\ov a\ov b}\big(G^{\ov c\un c\un a\un d}+\tfrac{1}{2}\tilde G^{\ov c\un d\un a\un c}\big)+G^{\ov c\ov b\ov a}{}_{\ov d\un c}\big(\tfrac{3}{2}D^{\ov d}F^{\un a\un b\un c}-4D^{\un b}F^{\ov d\un a\un c}\big)+G^{\ov c}{}_{\un c}{}^{\un b}{}_{\un d}\big(-2D^{\un a}D^{\un c}F^{\un d\ov a\ov b}-2D^{\un c}D^{\un a}F^{\un d\ov a\ov b}\big)+G^{\un a}{}_{\un c}\big(-D^{\un b}D^{\ov c}F^{\un c\ov a\ov b}+D^{\un c}D^{\ov c}F^{\un b\ov a\ov b}\big)+G^{\un b}{}_{\un c}\big(D^{\un a}D^{\ov c}F^{\un c\ov a\ov b}-D^{\un c}D^{\ov c}F^{\un a\ov a\ov b}\big)-2D_{\un c}F^{\un c\ov b}{}_{\ov d}G^{\un b\ov c\un a\ov d\ov a}\big]$\allowbreak\ 
$+G_{\un a\un b}\big[G_{\un c\ov a\ov b\un d}{}^{\un a}\big(-\tfrac{1}{2}D^{\un c}D^{\un b}F^{\un d\ov a\ov b}+\tfrac{1}{4}D^{\un c}D^{\un d}F^{\un b\ov a\ov b}+\tfrac{1}{2}D^{\un d}D^{\un b}F^{\un c\ov a\ov b}-\tfrac{1}{4}D^{\un d}D^{\un c}F^{\un b\ov a\ov b}\big)+D_{\un c}D_{\ov a}F^{\un a}{}_{\ov b\ov c}\big(-\tfrac{3}{4}G^{\un b\ov c\ov b\ov a\un c}+\tfrac{5}{8}G^{\un c\ov c\ov b\ov a\un b}-\tfrac{3}{4}G^{\un b\ov a\un c\ov c\ov b}\big)+G^{\un a}{}_{\ov a\ov b\ov c\un c}\big(-\tfrac{3}{4}D^{\ov c}D^{\un b}F^{\un c\ov a\ov b}+\tfrac{3}{8}D^{\ov c}D^{\un c}F^{\un b\ov a\ov b}-D^{\un b}D^{\ov c}F^{\un c\ov a\ov b}\big)+D_{\ov a}F_{\ov b}{}^{\un a}{}_{\un c}\big(\tfrac{1}{2}F^{\un c}{}_{\un d\un e}D^{\un d}D^{\ov a}F^{\ov b\un b\un e}-\tfrac{3}{2}D_{\un d}D^{\ov a}F^{\ov b\un b\un d}F^{\un c}\big)+G_{\ov a\ov b\un c}\big(\tfrac{1}{4}D^{\un a}D^{\un b}F^{\un c\ov a\ov b}-\tfrac{1}{2}D^{\un a}D^{\un c}F^{\un b\ov a\ov b}\big)+G^{\un a}{}_{\ov a\ov b\un c\un d}\big(\tfrac{1}{4}D^{\un c}D^{\un b}F^{\un d\ov a\ov b}-\tfrac{1}{8}D^{\un c}D^{\un d}F^{\un b\ov a\ov b}\big)-\tfrac{1}{2}D_{\ov a}F_{\ov b}{}^{\un b}{}_{\un c}D^{\un c}D^{\ov a}F^{\ov b\un a}{}_{\un d}F^{\un d}-\tfrac{3}{4}D^{\un a}D_{\ov a}F_{\un c\ov b\ov c}G^{\un c\ov c\ov b\ov a\un b}+D^{\un b}D_{\ov a}F_{\un c\ov b\ov c}G^{\un a\ov a\un c\ov c\ov b}-D_{\un c}D^{\un b}F^{\un c}{}_{\ov a\ov b}G^{\ov a\ov b\un a}-\tfrac{5}{8}D_{\un c}D^{\un c}F^{\un a}{}_{\ov a\ov b}G^{\ov b\ov a\un b}-\tfrac{1}{4}D_{\un c}D_{\ov a}F^{\un c}{}_{\ov b\ov c}G^{\un a\ov c\ov b\ov a\un b}-\tfrac{3}{8}D_{\ov a}D_{\ov b}F^{\un a}{}_{\ov c\ov d}G^{\ov a\ov d\ov c\ov b\un b}\big]$\allowbreak\ 
$+G_{\ov a\un a\un b\un c}\big[G_{\un d}{}^{\un b}{}_{\un e}\big(-D^{\un c}D^{\un a}F^{\ov a\un d\un e}+\tfrac{1}{2}D^{\un c}D^{\un d}F^{\ov a\un a\un e}+D^{\un d}D^{\un a}F^{\ov a\un c\un e}-\tfrac{1}{2}D^{\un d}D^{\un c}F^{\ov a\un a\un e}\big)+D^{\ov a}D_{\ov b}F^{\un c}{}_{\ov c\ov d}\big(-2G^{\un a\ov d\ov c\ov b\un b}-2G^{\un a\ov b\un b\ov d\ov c}\big)+D^{\un a}D_{\ov b}F^{\un b}{}_{\ov c\ov d}\big(-4G^{\ov a\ov d\ov c\ov b\un c}-4G^{\ov b\ov d\ov c\ov a\un c}\big)+D_{\un d}D^{\un a}F^{\un b}{}_{\ov b\ov c}\big(-G^{\un c\ov a\un d\ov c\ov b}+G^{\un d\ov a\un c\ov c\ov b}\big)+G_{\ov b\ov c}{}^{\un b}\big(-2D^{\un a}D^{\ov a}F^{\un c\ov b\ov c}+D^{\un c}D^{\ov a}F^{\un a\ov b\ov c}\big)+G^{\un c\un b}{}_{\un d}\big(D_{\un e}D^{\un a}F^{\ov a\un d\un e}+\tfrac{1}{2}D_{\un e}D^{\un e}F^{\ov a\un a\un d}\big)-\tfrac{3}{2}D_{\ov b}D^{\un a}F^{\un b}{}_{\ov c\ov d}G^{\ov a\ov d\ov c\ov b\un c}\big]$\allowbreak\ 
$+G_{\un a\un b\un c}\big[D_{\ov a}F_{\ov b}{}^{\un b}{}_{\un d}\big(\tfrac{1}{2}F^{\un a\un d}{}_{\un e}D^{\ov a}F^{\ov b\un c\un e}+\tfrac{1}{2}D^{\ov a}F^{\ov b\un a\un c}F^{\un d}\big)+G_{\un d}{}^{\un a}{}_{\un e}\big(\tfrac{1}{2}D^{\un b}F^{\un c\un d\un e}+\tfrac{1}{2}D^{\un d}F^{\un b\un c\un e}\big)-\tfrac{1}{2}D_{\un d}F^{\un a\un c}{}_{\un e}G^{\un d\un b\un e}+\tfrac{3}{2}D_{\ov a}F_{\ov b}{}^{\un a\un b}D^{\ov a}F^{\ov b\un c}{}_{\un d}F^{\un d}\big]$\allowbreak\ 
$+D_{\ov a}D_{\ov b}F_{\un a\ov c\ov d}\big[F^{\un a}F_{\un b}\{2G^{\ov a\ov d\ov c\ov b\un b}+2G^{\ov b\ov d\ov c\ov a\un b}\}+\tilde G^{\ov a}{}_{\un b}{}^{\un a}{}_{\un c}\big(\tfrac{1}{2}G^{\un c\ov d\ov c\ov b\un b}+\tfrac{1}{2}G^{\un c\ov b\un b\ov d\ov c}\big)\big]$\allowbreak\ 
$-2D_{\un a}D_{\ov a}F_{\un b\ov b\ov c}G^{\ov b\ov c}{}_{\un c}\tilde G^{\ov a\un c\un a\un b}$
\end{flushleft}

\paragraph*{Terms with 6 fluxes and 2 derivatives (3536 terms).}\nopagebreak
\begin{flushleft}\scriptsize
$G_{\ov a\un a\ov b\un b}\big[F_{\un c}{}^{\ov b}{}_{\ov c}\big(F^{\un a}\{F_{\un d}{}^{\ov a}{}_{\ov d}\big[-\tfrac{7}{2}D^{\un b}D^{\un c}F^{\un d\ov c\ov d}+\tfrac{9}{2}D^{\un b}D^{\un d}F^{\un c\ov c\ov d}+D^{\un c}D^{\un b}F^{\un d\ov c\ov d}-\tfrac{1}{2}D^{\un d}D^{\un b}F^{\un c\ov c\ov d}-2D^{\un d}D^{\un c}F^{\un b\ov c\ov d}\big]+F_{\un d}\big[-4D^{\un b}D^{\un c}F^{\un d\ov a\ov c}+2D^{\un b}D^{\un d}F^{\un c\ov a\ov c}-D^{\un d}D^{\un b}F^{\un c\ov a\ov c}+2D^{\un d}D^{\un c}F^{\un b\ov a\ov c}\big]+F^{\un b\un c}{}_{\un d}\big[3D_{\un e}D^{\un d}F^{\un e\ov a\ov c}-3D_{\un e}D^{\un e}F^{\un d\ov a\ov c}\big]+F^{\un b}{}_{\un d\un e}\big[-3D^{\un d}D^{\un c}F^{\un e\ov a\ov c}+\tfrac{3}{2}D^{\un d}D^{\un e}F^{\un c\ov a\ov c}\big]+F^{\un c\ov c}{}_{\ov d}\big[-3D_{\un d}D^{\un b}F^{\un d\ov a\ov d}+\tfrac{3}{2}D_{\un d}D^{\un d}F^{\un b\ov a\ov d}\big]+F_{\ov d}{}^{\un b}{}_{\un d}\big[-4D^{\un c}D^{\ov d}F^{\un d\ov a\ov c}+\tfrac{5}{2}D^{\un d}D^{\ov d}F^{\un c\ov a\ov c}\big]+D^{\un b}F_{\un d}{}^{\ov a}{}_{\ov d}\big[-\tfrac{13}{2}D^{\un c}F^{\un d\ov c\ov d}+\tfrac{3}{2}D^{\un d}F^{\un c\ov c\ov d}\big]+D_{\un d}F^{\un b\ov a}{}_{\ov d}\big[10D^{\un c}F^{\un d\ov c\ov d}-D^{\un d}F^{\un c\ov c\ov d}\big]+D_{\un d}F^{\un b\un d}{}_{\un e}\big[-3D^{\un c}F^{\un e\ov a\ov c}+\tfrac{3}{2}D^{\un e}F^{\un c\ov a\ov c}\big]-3F^{\un c}{}_{\un d\un e}D^{\un d}D^{\un b}F^{\un e\ov a\ov c}-3D^{\un c}F^{\un b\ov c}{}_{\ov d}D_{\un d}F^{\un d\ov a\ov d}+\tfrac{9}{2}D_{\un d}F_{\ov d}{}^{\un b\un d}D^{\ov d}F^{\un c\ov a\ov c}\}+F_{\un d}\{F^{\un b\ov a}{}_{\ov d}\big[-D^{\un c}D^{\un a}F^{\un d\ov c\ov d}+D^{\un c}D^{\un d}F^{\un a\ov c\ov d}\big]+F^{\un b\un c}{}_{\un e}\big[-2D^{\un e}D^{\un a}F^{\un d\ov a\ov c}+D^{\un e}D^{\un d}F^{\un a\ov a\ov c}\big]+F^{\un b\un d}{}_{\un e}\big[-D^{\un c}D^{\un a}F^{\un e\ov a\ov c}+\tfrac{1}{2}D^{\un c}D^{\un e}F^{\un a\ov a\ov c}\big]+F^{\un c\ov c}{}_{\ov d}\big[2D^{\un b}D^{\un a}F^{\un d\ov a\ov d}-\tfrac{3}{4}D^{\un b}D^{\un d}F^{\un a\ov a\ov d}\big]+F^{\un c\un d}{}_{\un e}\big[2D^{\un b}D^{\un a}F^{\un e\ov a\ov c}-\tfrac{1}{2}D^{\un b}D^{\un e}F^{\un a\ov a\ov c}\big]+D^{\un a}F^{\un d\ov a}{}_{\ov d}\big[4D^{\un b}F^{\un c\ov c\ov d}-8D^{\un c}F^{\un b\ov c\ov d}\big]+D^{\un b}F^{\un a\un d}{}_{\un e}\big[D^{\un c}F^{\un e\ov a\ov c}-\tfrac{1}{2}D^{\un e}F^{\un c\ov a\ov c}\big]+D^{\un d}F^{\un a\ov a}{}_{\ov d}\big[-\tfrac{7}{4}D^{\un b}F^{\un c\ov c\ov d}+\tfrac{7}{2}D^{\un c}F^{\un b\ov c\ov d}\big]-F^{\un a\un b}{}_{\un e}D^{\un c}D^{\un e}F^{\un d\ov a\ov c}\}+D_{\un d}F^{\un c\ov c}{}_{\ov d}\{\tfrac{49}{2}F^{\un a\un b}{}_{\un e}D^{\un e}F^{\un d\ov a\ov d}-\tfrac{17}{4}F^{\un b\un d}{}_{\un e}D^{\un e}F^{\un a\ov a\ov d}-13G^{\un b\ov a\ov d\un d\un a}+22G^{\un d\ov d\ov a\un a\un b}-26G^{\un a\ov a\un b\ov d\un d}+13G^{\un a\ov a\un d\ov d\un b}-4G^{\un a\ov d\un b\ov a\un d}+26G^{\un a\ov d\un d\ov a\un b}-18G^{\un b\ov d\un d\ov a\un a}-2G^{\un d\ov a\un a\ov d\un b}-22G^{\un d\ov d\un a\ov a\un b}+11G^{\un d\ov d\un b\ov a\un a}\}+F^{\un a}{}_{\un d\un e}\{F^{\un b\un c}{}_{\un f}\big[D^{\un d}D^{\un e}F^{\un f\ov a\ov c}-D^{\un d}D^{\un f}F^{\un e\ov a\ov c}\big]+F^{\un b\un e}{}_{\un f}\big[D^{\un d}D^{\un c}F^{\un f\ov a\ov c}-\tfrac{1}{2}D^{\un d}D^{\un f}F^{\un c\ov a\ov c}\big]+F^{\un c\ov c}{}_{\ov d}\big[D^{\un d}D^{\un b}F^{\un e\ov a\ov d}-\tfrac{1}{2}D^{\un d}D^{\un e}F^{\un b\ov a\ov d}\big]+D^{\un d}F^{\un b\un e}{}_{\un f}\big[D^{\un c}F^{\un f\ov a\ov c}-\tfrac{1}{2}D^{\un f}F^{\un c\ov a\ov c}\big]+F^{\un c\un e}{}_{\un f}D^{\un d}D^{\un b}F^{\un f\ov a\ov c}+2D^{\un b}F^{\un c\ov c}{}_{\ov d}D^{\un d}F^{\un e\ov a\ov d}\}+F_{\un d}{}^{\ov a}{}_{\ov d}\{F^{\un d\ov d}{}_{\ov e}\big[-D^{\un b}D^{\un a}F^{\un c\ov c\ov e}+10D^{\un b}D^{\un c}F^{\un a\ov c\ov e}-4D^{\un c}D^{\un a}F^{\un b\ov c\ov e}+2D^{\un c}D^{\un b}F^{\un a\ov c\ov e}\big]+F^{\un a\un b}{}_{\un e}\big[-20D^{\un c}D^{\un d}F^{\un e\ov c\ov d}+10D^{\un c}D^{\un e}F^{\un d\ov c\ov d}+\tfrac{13}{2}D^{\un e}D^{\un d}F^{\un c\ov c\ov d}\big]+F^{\un c\ov c}{}_{\ov e}\big[5D^{\un b}D^{\un a}F^{\un d\ov d\ov e}-8D^{\un b}D^{\un d}F^{\un a\ov d\ov e}\big]+\tfrac{1}{2}D^{\un a}F^{\un d\ov d}{}_{\ov e}D^{\un b}F^{\un c\ov c\ov e}\}+D^{\un a}F_{\un d}{}^{\ov a}{}_{\ov d}\{-20G^{\un c\ov c\ov d\un d\un b}-20G^{\un b\ov d\un d\ov c\un c}-30G^{\un c\ov c\un b\ov d\un d}+8G^{\un c\ov d\un b\ov c\un d}+27G^{\un d\ov d\un b\ov c\un c}-54G^{\un d\ov d\un c\ov c\un b}\}+F_{\ov d}{}^{\un b}{}_{\un d}\{12F^{\un a\ov a}{}_{\ov e}D^{\un c}D^{\ov d}F^{\un d\ov c\ov e}+6F^{\un c\ov c}{}_{\ov e}D^{\un d}D^{\ov d}F^{\un a\ov a\ov e}+4F^{\un d\ov d}{}_{\ov e}D^{\un c}D^{\ov e}F^{\un a\ov a\ov c}+10D^{\un d}F^{\un a\ov d}{}_{\ov e}D^{\ov e}F^{\un c\ov a\ov c}\}+D^{\ov a}F^{\un a}{}_{\ov d\ov e}\{4G^{\ov c\ov d\un c\ov e\un b}+4\tilde G^{\ov e\ov d\un b\ov c\un c}-2G^{\un b\ov e\ov d\ov c\un c}-2G^{\un b\ov c\un c\ov e\ov d}\}+D^{\un c}F_{\un d}{}^{\ov c}{}_{\ov d}\{-\tfrac{63}{2}F^{\un a\un b}{}_{\un e}D^{\un e}F^{\un d\ov a\ov d}+8G^{\un b\ov a\ov d\un d\un a}-54G^{\un d\ov d\ov a\un a\un b}-20G^{\un a\ov a\un d\ov d\un b}\}+D_{\un d}F^{\un a\un b}{}_{\un e}\{-6G^{\un d\ov c\ov a\un e\un c}+8G^{\un c\ov c\un e\ov a\un d}+3G^{\un d\ov c\un e\ov a\un c}-3G^{\un e\ov c\un d\ov a\un c}\}+D_{\un d}F^{\un b\un c}{}_{\un e}\{-2G^{\un a\ov c\ov a\un d\un e}+5G^{\un e\ov c\ov a\un a\un d}-6G^{\un d\ov a\un a\ov c\un e}-4G^{\un e\ov a\un a\ov c\un d}\}+\tilde G_{\ov d}{}^{\un a\un b}{}_{\un d}\{-11D^{\ov d}D^{\un c}F^{\un d\ov a\ov c}+\tfrac{11}{2}D^{\ov d}D^{\un d}F^{\un c\ov a\ov c}-16D^{\un c}D^{\ov d}F^{\un d\ov a\ov c}+\tfrac{17}{2}D^{\un d}D^{\ov d}F^{\un c\ov a\ov c}\}+G^{\un c}{}_{\un d}\{-2D^{\un a}D^{\un d}F^{\un b\ov a\ov c}+\tfrac{3}{4}D^{\un b}D^{\un a}F^{\un d\ov a\ov c}-2D^{\un d}D^{\un a}F^{\un b\ov a\ov c}+D^{\un d}D^{\un b}F^{\un a\ov a\ov c}\}+D_{\ov d}F^{\un a\un b}{}_{\un d}\{14G^{\ov d\ov c\un c\ov a\un d}-7G^{\ov d\ov c\un d\ov a\un c}-4G^{\un c\ov d\un d\ov c\ov a}\}+D_{\ov d}F^{\un b\un c}{}_{\un d}\{8\tilde G^{\ov c\ov a\un d\ov d\un a}+10G^{\un a\ov c\ov a\ov d\un d}-4G^{\un d\ov d\un a\ov c\ov a}\}+D_{\ov d}F^{\un c\ov c}{}_{\ov e}\{34G^{\ov d\ov e\un a\ov a\un b}-17G^{\ov d\ov e\un b\ov a\un a}+24\tilde G^{\ov a\ov e\un b\ov d\un a}\}+D^{\un a}D_{\ov d}F_{\un d}{}^{\ov a\ov c}\{-16G^{\ov d\un b\un c\un d}+16G^{\ov d\un c\un b\un d}-16G^{\ov d\un d\un b\un c}\}+\tilde G_{\ov d}{}^{\un a\un c}{}_{\un d}\{-3D^{\ov d}D^{\un b}F^{\un d\ov a\ov c}-4D^{\un b}D^{\ov d}F^{\un d\ov a\ov c}-D^{\un d}D^{\ov d}F^{\un b\ov a\ov c}\}+G^{\un b}{}_{\un d}\{-2D^{\un c}D^{\un a}F^{\un d\ov a\ov c}+D^{\un c}D^{\un d}F^{\un a\ov a\ov c}+D^{\un d}D^{\un a}F^{\un c\ov a\ov c}\}+F^{\un a}{}_{\ov d\ov e}D_{\un d}F^{\un d\ov d\ov e}\big[D^{\un b}F^{\un c\ov a\ov c}-2D^{\un c}F^{\un b\ov a\ov c}\big]+F_{\un d\ov d\ov e}D^{\un d}F^{\un a\ov d\ov e}\big[\tfrac{1}{2}D^{\un b}F^{\un c\ov a\ov c}-D^{\un c}F^{\un b\ov a\ov c}\big]+D^{\ov a}F^{\un b}{}_{\ov d\ov e}\{4G^{\un a\ov e\ov d\ov c\un c}+4G^{\un a\ov c\un c\ov e\ov d}\}+D^{\un b}F^{\un a\ov a}{}_{\ov d}\{-4G^{\ov c\ov d\un c}+2G^{\ov d\ov c\un c}\}+D^{\un c}F^{\un a\ov a}{}_{\ov d}\{G^{\ov c\ov d\un b}-2G^{\ov d\ov c\un b}\}+D^{\un c}F_{\un d}{}^{\ov a}{}_{\ov d}\{-2G^{\un a\ov c\un b\ov d\un d}+8G^{\un a\ov d\un b\ov c\un d}\}+D_{\un d}F^{\un a\un c}{}_{\un e}\{-8G^{\un b\ov c\un e\ov a\un d}+6G^{\un d\ov c\un b\ov a\un e}\}+D_{\un d}F^{\un b\ov a}{}_{\ov d}\{-G^{\un c\ov d\ov c\un a\un d}+8G^{\un d\ov c\ov d\un a\un c}\}+D^{\un b}D^{\un a}F_{\un d}{}^{\ov c}{}_{\ov d}\{-2G^{\ov a\un c\ov d\un d}+4G^{\ov a\un d\ov d\un c}\}+D_{\un d}D_{\ov d}F^{\un c\ov a\ov c}\{-6G^{\ov d\un a\un b\un d}-8G^{\ov d\un d\un a\un b}\}+G^{\ov a\ov c}{}_{\ov d\un d}\{3D^{\ov d}D^{\un a}F^{\un b\un c\un d}+2D^{\un b}D^{\un a}F^{\ov d\un c\un d}\}+G^{\ov a}{}_{\ov d\ov e}{}^{\un c}\{3D^{\ov e}D^{\un a}F^{\un b\ov c\ov d}+4D^{\un b}D^{\ov e}F^{\un a\ov c\ov d}\}+G^{\ov c}{}_{\ov d\ov e}{}^{\un b}\{4D^{\un a}D^{\ov e}F^{\un c\ov a\ov d}+4D^{\un c}D^{\ov e}F^{\un a\ov a\ov d}\}+G^{\ov c\ov a}{}_{\un d}\{-2D^{\un b}F^{\un a\un c\un d}+2D^{\un c}F^{\un a\un b\un d}\}+G^{\ov c\un b}{}_{\ov d\un d}\{-8D^{\un c}D^{\un a}F^{\un d\ov a\ov d}+20D^{\un d}D^{\un a}F^{\un c\ov a\ov d}\}+G_{\ov d}{}^{\un b\un a}{}_{\un d}\{-8D^{\ov d}D^{\un c}F^{\un d\ov a\ov c}+4D^{\ov d}D^{\un d}F^{\un c\ov a\ov c}\}+G_{\ov d\un d}{}^{\un b\un c}\{-8D^{\ov d}D^{\un a}F^{\un d\ov a\ov c}+4D^{\ov d}D^{\un d}F^{\un a\ov a\ov c}\}+G^{\un c\ov c}{}_{\un d}{}^{\ov a}{}_{\un e}\{-8D^{\un a}F^{\un b\un d\un e}-8D^{\un b}F^{\un a\un d\un e}\}+G^{\un a}{}_{\un d}\{D^{\un b}D^{\un d}F^{\un c\ov a\ov c}+\tfrac{5}{4}D^{\un c}D^{\un b}F^{\un d\ov a\ov c}\}-4D^{\un a}F^{\un b\ov a}{}_{\ov d}G^{\ov d\ov c\un c}+8D^{\un a}F^{\un c}{}_{\un d\un e}G^{\un b\ov c\un d\ov a\un e}-12D^{\un b}F^{\un c}{}_{\un d\un e}G^{\un d\ov a\un a\ov c\un e}-6D^{\un b}F_{\un d}{}^{\ov a}{}_{\ov d}G^{\un d\ov c\ov d\un a\un c}-2D^{\un c}F^{\un a\ov c}{}_{\ov d}G^{\ov d\ov a\un b}+16D_{\un d}F^{\un a\ov a}{}_{\ov d}G^{\un c\ov c\ov d\un d\un b}-3D_{\un d}F^{\un a\un b\un d}G^{\ov c\ov a\un c}+2D_{\un d}F^{\un a\un d}{}_{\un e}G^{\un b\ov c\un c\ov a\un e}+D_{\un d}F^{\un c\ov a}{}_{\ov d}G^{\un b\ov d\ov c\un a\un d}+10D_{\ov d}F^{\un a\ov a}{}_{\ov e}G^{\ov d\ov c\un c\ov e\un b}-14D_{\ov d}F^{\un a\un c}{}_{\un d}G^{\ov d\ov c\un b\ov a\un d}+4D^{\un a}D^{\ov a}F^{\un b}{}_{\ov d\ov e}G^{\ov d\ov e\ov c\un c}+2D^{\un b}D^{\ov c}F^{\un c}{}_{\ov d\ov e}G^{\ov d\ov e\ov a\un a}-4D^{\un b}D_{\un d}F^{\un a\ov c}{}_{\ov d}G^{\ov a\un d\ov d\un c}+2D^{\un b}D_{\ov d}F^{\un c\ov c}{}_{\ov e}G^{\ov a\ov e\ov d\un a}+12D^{\un c}D^{\un a}F_{\un d}{}^{\ov c}{}_{\ov d}G^{\ov a\un b\ov d\un d}+4D^{\un c}D_{\ov d}F_{\un d}{}^{\ov a\ov c}\tilde G^{\ov d\un d\un a\un b}-4D_{\un d}D^{\un a}F^{\un b\ov c}{}_{\ov d}G^{\ov a\un c\ov d\un d}+4D_{\un d}D_{\ov d}F^{\un a\ov a\ov c}\tilde G^{\ov d\un d\un b\un c}-4D_{\un d}D_{\ov d}F^{\un b\ov a\ov c}G^{\ov d\un a\un c\un d}\big)+F_{\un c}\big(F^{\un a}\{F_{\un d}{}^{\ov a}{}_{\ov c}\big[-2D^{\un b}D^{\un c}F^{\un d\ov b\ov c}+4D^{\un b}D^{\un d}F^{\un c\ov b\ov c}-D^{\un c}D^{\un d}F^{\un b\ov b\ov c}\big]+F_{\ov c}{}^{\un b}{}_{\un d}\big[-2D^{\un c}D^{\ov c}F^{\un d\ov a\ov b}+4D^{\un d}D^{\ov c}F^{\un c\ov a\ov b}\big]+D^{\un b}F_{\un d}{}^{\ov a}{}_{\ov c}\big[-3D^{\un c}F^{\un d\ov b\ov c}+4D^{\un d}F^{\un c\ov b\ov c}\big]+D^{\un b}F_{\un d}{}^{\ov b}{}_{\ov c}\big[5D^{\un c}F^{\un d\ov a\ov c}-8D^{\un d}F^{\un c\ov a\ov c}\big]+D_{\un d}F^{\un b\ov b}{}_{\ov c}\big[-3D^{\un c}F^{\un d\ov a\ov c}+2D^{\un d}F^{\un c\ov a\ov c}\big]+4D^{\ov a}F^{\un b}{}_{\ov c\ov d}D^{\ov b}F^{\un c\ov c\ov d}-2D^{\ov a}F^{\un c}{}_{\ov c\ov d}D^{\ov b}F^{\un b\ov c\ov d}+2D^{\un c}F_{\un d}{}^{\ov b}{}_{\ov c}D^{\un d}F^{\un b\ov a\ov c}\}+F_{\ov c}{}^{\un b}{}_{\un d}\{F^{\ov c\un c}{}_{\un e}\big[-2D^{\un d}D^{\un a}F^{\un e\ov a\ov b}+\tfrac{1}{2}D^{\un d}D^{\un e}F^{\un a\ov a\ov b}\big]+D^{\un d}F^{\ov c\un c}{}_{\un e}\big[-D^{\un a}F^{\un e\ov a\ov b}+\tfrac{1}{2}D^{\un e}F^{\un a\ov a\ov b}\big]+2F^{\un a\ov a}{}_{\ov d}D^{\un d}D^{\ov c}F^{\un c\ov b\ov d}-2F^{\un a\ov b}{}_{\ov d}D^{\un d}D^{\ov c}F^{\un c\ov a\ov d}+F^{\un d\ov c}{}_{\ov d}D^{\un a}D^{\ov d}F^{\un c\ov a\ov b}-\tfrac{1}{2}F_{\un e}{}^{\ov a\ov b}D^{\un d}D^{\ov c}F^{\un a\un c\un e}+D^{\ov c}F^{\un d\ov b}{}_{\ov d}D^{\un a}F^{\un c\ov a\ov d}\}+F_{\un d}{}^{\ov a}{}_{\ov c}\{F^{\un a\un c\un d}\big[6D_{\un e}D^{\un b}F^{\un e\ov b\ov c}-3D_{\un e}D^{\un e}F^{\un b\ov b\ov c}\big]+F^{\un b\ov b}{}_{\ov d}\big[D^{\un d}D^{\un a}F^{\un c\ov c\ov d}-\tfrac{1}{2}D^{\un d}D^{\un c}F^{\un a\ov c\ov d}\big]+D^{\un b}F^{\un d\ov c}{}_{\ov d}\big[-2D^{\un a}F^{\un c\ov b\ov d}+\tfrac{1}{2}D^{\un c}F^{\un a\ov b\ov d}\big]-F^{\un a\un b}{}_{\un e}D^{\un d}D^{\un c}F^{\un e\ov b\ov c}-F^{\un b\un c}{}_{\un e}D^{\un d}D^{\un a}F^{\un e\ov b\ov c}\}+D^{\un b}F_{\un d}{}^{\ov b}{}_{\ov c}\{F^{\un d}\big[4D^{\un a}F^{\un c\ov a\ov c}-4D^{\un c}F^{\un a\ov a\ov c}\big]+4G^{\un d\ov c\ov a\un c\un a}+2G^{\un a\ov a\un c\ov c\un d}+2G^{\un a\ov c\un c\ov a\un d}-\tfrac{7}{4}G^{\un c\ov a\un a\ov c\un d}-G^{\un d\ov a\un a\ov c\un c}\}+D_{\un d}F^{\un d\ov a}{}_{\ov c}\{\tfrac{3}{2}F^{\un a\un c}{}_{\un e}D^{\un e}F^{\un b\ov b\ov c}+3G^{\un a\ov b\ov c\un c\un b}+3G^{\un b\ov b\ov c\un c\un a}-3G^{\un c\ov b\ov c\un a\un b}-3G^{\un a\ov b\un c\ov c\un b}+3G^{\un a\ov c\un c\ov b\un b}-\tfrac{3}{2}G^{\un c\ov c\un a\ov b\un b}\}+D_{\un d}F_{\ov c}{}^{\un b\un d}\{\tfrac{3}{2}F^{\ov c\un c}{}_{\un e}D^{\un e}F^{\un a\ov a\ov b}-\tfrac{3}{2}F_{\un e}{}^{\ov a\ov b}D^{\ov c}F^{\un a\un c\un e}+6G^{\ov c\ov b\un c\ov a\un a}+6G^{\un a\ov b\ov a\ov c\un c}-3G^{\un a\ov c\un c\ov a\ov b}-\tfrac{3}{2}G^{\un c\ov c\un a\ov b\ov a}\}+F_{\un d}{}^{\ov a\ov b}\{F^{\un d}{}_{\ov c\ov d}\big[-\tfrac{1}{2}D^{\un b}D^{\un a}F^{\un c\ov c\ov d}+\tfrac{3}{16}D^{\un b}D^{\un c}F^{\un a\ov c\ov d}\big]+D^{\un b}F^{\un d}{}_{\ov c\ov d}\big[-D^{\un a}F^{\un c\ov c\ov d}+\tfrac{7}{16}D^{\un c}F^{\un a\ov c\ov d}\big]\}+D^{\un c}F^{\un a\ov a}{}_{\ov c}\{-3F^{\un b}{}_{\un d\un e}D^{\un d}F^{\un e\ov b\ov c}+D_{\un d}F^{\un b\ov b\ov c}F^{\un d}-\tfrac{9}{2}G^{\ov b\ov c\un b}+\tfrac{15}{4}G^{\ov c\ov b\un b}\}+D_{\un d}F^{\un a\un c}{}_{\un e}\{3G^{\un b\ov b\un d\ov a\un e}-G^{\un b\ov b\un e\ov a\un d}-G^{\un d\ov b\un b\ov a\un e}+\tfrac{1}{2}G^{\un e\ov b\un b\ov a\un d}\}+D_{\un d}F^{\un b\ov a}{}_{\ov c}\{-4G^{\un a\ov b\un c\ov c\un d}+2G^{\un a\ov c\un c\ov b\un d}+G^{\un c\ov b\un a\ov c\un d}-G^{\un c\ov c\un a\ov b\un d}\}+D_{\un d}F^{\un d\ov b}{}_{\ov c}\{-3F^{\un a\un b}{}_{\un e}D^{\un e}F^{\un c\ov a\ov c}+3G^{\un a\ov a\un b\ov c\un c}-3G^{\un a\ov c\un c\ov a\un b}+3G^{\un c\ov c\un a\ov a\un b}\}+D_{\un d}D_{\ov c}F^{\un c\ov a\ov b}\{-2G^{\ov c\un b\un a\un d}+G^{\ov c\un d\un a\un b}-\tilde G^{\ov c\un a\un b\un d}+\tfrac{1}{2}\tilde G^{\ov c\un d\un a\un b}\}+D_{\un d}D_{\ov c}F^{\un d\ov a\ov b}\{-6G^{\ov c\un b\un a\un c}+3G^{\ov c\un c\un a\un b}-3\tilde G^{\ov c\un a\un b\un c}+\tfrac{3}{2}\tilde G^{\ov c\un c\un a\un b}\}+G^{\ov a\ov b}{}_{\ov c\un d}\{-\tfrac{1}{2}D^{\un b}D^{\un c}F^{\ov c\un a\un d}+D^{\un b}D^{\un d}F^{\ov c\un a\un c}+D^{\un d}D^{\un a}F^{\ov c\un b\un c}+\tfrac{1}{2}D^{\un d}D^{\un c}F^{\ov c\un a\un b}\}+D^{\un a}F^{\un c\ov a}{}_{\ov c}\{6F^{\un b}{}_{\un d\un e}D^{\un d}F^{\un e\ov b\ov c}+9G^{\ov b\ov c\un b}-6G^{\ov c\ov b\un b}\}+D^{\un a}F_{\un d}{}^{\ov a}{}_{\ov c}\{\tfrac{3}{4}G^{\un c\ov c\un d\ov b\un b}+4G^{\un d\ov b\un c\ov c\un b}-4G^{\un d\ov c\un c\ov b\un b}\}+D^{\un b}F_{\un d}{}^{\ov a\ov b}\{-\tfrac{5}{8}G^{\un a\un c\un d}+\tfrac{7}{16}G^{\un c\un a\un d}+\tfrac{7}{8}G^{\un d\un a\un c}\}+D_{\un d}F^{\un a\ov a}{}_{\ov c}\{-\tfrac{1}{2}G^{\un b\ov b\ov c\un c\un d}-\tfrac{3}{2}G^{\un d\ov b\un c\ov c\un b}+\tfrac{5}{4}G^{\un d\ov c\un c\ov b\un b}\}+D_{\un d}F^{\un a\un b}{}_{\un e}\{\tfrac{1}{2}F_{\ov c}{}^{\un c\un e}D^{\ov c}F^{\un d\ov a\ov b}+G^{\un c\ov a\un e\ov b\un d}+2G^{\un e\ov b\un c\ov a\un d}\}+D_{\un d}F^{\un b\ov b}{}_{\ov c}\{-G^{\un d\ov c\ov a\un c\un a}+6G^{\un a\ov a\un c\ov c\un d}-\tfrac{9}{4}G^{\un c\ov a\un a\ov c\un d}\}+D_{\un d}F_{\ov c}{}^{\un a\un d}\{-6G^{\ov c\ov b\un c\ov a\un b}+3\tilde G^{\ov b\ov a\un b\ov c\un c}-6\tilde G^{\ov b\ov a\un c\ov c\un b}\}+D^{\un b}D_{\ov c}F_{\un d}{}^{\ov a\ov b}\{-4G^{\ov c\un c\un a\un d}+2G^{\ov c\un d\un a\un c}-\tilde G^{\ov c\un a\un c\un d}\}+G^{\ov a\ov b}{}_{\ov c}{}^{\un c}\{\tfrac{3}{2}D_{\un d}D^{\ov c}F^{\un a\un b\un d}+3D_{\un d}D^{\un a}F^{\ov c\un b\un d}+\tfrac{3}{2}D_{\un d}D^{\un d}F^{\ov c\un a\un b}\}+F^{\un b}{}_{\ov c\ov d}D_{\un d}F^{\un d\ov c\ov d}\big[-\tfrac{13}{8}D^{\un a}F^{\un c\ov a\ov b}+\tfrac{13}{16}D^{\un c}F^{\un a\ov a\ov b}\big]+F_{\un d\ov c\ov d}D^{\un d}F^{\un b\ov c\ov d}\big[-\tfrac{9}{8}D^{\un a}F^{\un c\ov a\ov b}+\tfrac{9}{16}D^{\un c}F^{\un a\ov a\ov b}\big]+D^{\ov a}F^{\un a}{}_{\ov c\ov d}\{\tfrac{1}{2}G^{\un b\ov d\ov c\ov b\un c}+\tfrac{1}{2}G^{\un b\ov b\un c\ov d\ov c}\}+D^{\ov a}F^{\un b}{}_{\ov c\ov d}\{-G^{\un a\ov d\ov c\ov b\un c}-G^{\un a\ov b\un c\ov d\ov c}\}+D^{\ov a}F^{\un c}{}_{\ov c\ov d}\{-2G^{\un b\ov d\ov c\ov b\un a}-2G^{\un b\ov b\un a\ov d\ov c}\}+D^{\ov b}F^{\un c}{}_{\ov c\ov d}\{G^{\un b\ov d\ov c\ov a\un a}+G^{\un b\ov a\un a\ov d\ov c}\}+D^{\un c}F_{\un d}{}^{\ov b}{}_{\ov c}\{\tfrac{7}{2}G^{\un a\ov a\un b\ov c\un d}+\tfrac{3}{2}G^{\un a\ov c\un d\ov a\un b}\}+D_{\un d}F^{\un a\ov a\ov b}\{\tfrac{3}{16}G^{\un b\un c\un d}+\tfrac{7}{16}G^{\un b\un d\un c}\}+D_{\un d}F^{\un b\ov a\ov b}\{-\tfrac{7}{16}G^{\un d\un a\un c}-\tfrac{3}{16}G^{\un d\un c\un a}\}+D_{\un d}F^{\un b\un d}{}_{\un e}\{6G^{\un a\ov a\un c\ov b\un e}-3G^{\un c\ov a\un a\ov b\un e}\}+D_{\un d}F^{\un d\ov a\ov b}\{\tfrac{3}{2}G^{\un a\un c\un b}-\tfrac{9}{16}G^{\un c\un a\un b}\}+D_{\ov c}F^{\un a\ov a}{}_{\ov d}\{-\tfrac{3}{2}G^{\un b\ov b\ov d\ov c\un c}-\tfrac{3}{2}G^{\un b\ov c\un c\ov b\ov d}\}+D_{\ov c}F^{\un a\ov b}{}_{\ov d}\{-3G^{\un b\ov d\ov a\ov c\un c}-3G^{\un b\ov c\un c\ov d\ov a}\}+D_{\ov c}F^{\un a\un b}{}_{\un d}\{-\tfrac{1}{2}G^{\un d\ov b\ov a\ov c\un c}-\tfrac{1}{2}G^{\un d\ov c\un c\ov b\ov a}\}+D_{\un d}D^{\un a}F^{\un c\ov a}{}_{\ov c}\{-2G^{\ov b\un b\ov c\un d}+3G^{\ov b\un d\ov c\un b}\}+D_{\un d}D^{\un c}F^{\un a\ov a}{}_{\ov c}\{\tfrac{5}{4}G^{\ov b\un b\ov c\un d}-\tfrac{3}{2}G^{\ov b\un d\ov c\un b}\}+D_{\un d}D_{\ov c}F^{\un b\ov a\ov b}\{2G^{\ov c\un c\un a\un d}+2G^{\ov c\un d\un a\un c}\}+G^{\un a\un c}\{\tfrac{13}{8}D_{\un d}D^{\un b}F^{\un d\ov a\ov b}-\tfrac{13}{16}D_{\un d}D^{\un d}F^{\un b\ov a\ov b}\}+G^{\un a}{}_{\un d}\{\tfrac{5}{16}D^{\un b}D^{\un c}F^{\un d\ov a\ov b}-\tfrac{1}{2}D^{\un b}D^{\un d}F^{\un c\ov a\ov b}\}+G^{\un b}{}_{\un d}\{-\tfrac{3}{8}D^{\un d}D^{\un a}F^{\un c\ov a\ov b}+\tfrac{3}{16}D^{\un d}D^{\un c}F^{\un a\ov a\ov b}\}+G^{\un c}{}_{\un d}\{-\tfrac{9}{8}D^{\un b}D^{\un a}F^{\un d\ov a\ov b}+\tfrac{9}{16}D^{\un b}D^{\un d}F^{\un a\ov a\ov b}\}+\tfrac{1}{2}F^{\un a\un b}{}_{\un d}D_{\un e}F_{\ov c}{}^{\un c\un d}D^{\ov c}F^{\un e\ov a\ov b}-\tfrac{3}{2}F_{\ov c\un d\un e}D^{\ov c}F^{\un a\un b\un c}D^{\un e}F^{\un d\ov a\ov b}-3D^{\un a}F^{\un b\un c}{}_{\un d}G^{\ov a\ov b\un d}-\tfrac{7}{8}D^{\un a}F_{\un d}{}^{\ov a\ov b}G^{\un b\un d\un c}+\tfrac{1}{2}D^{\un b}F_{\un d}{}^{\ov a}{}_{\ov c}G^{\un c\ov b\un a\ov c\un d}-6D_{\un d}F^{\un c\ov b}{}_{\ov c}G^{\un a\ov a\un b\ov c\un d}-D^{\un b}D^{\ov a}F^{\un a}{}_{\ov c\ov d}G^{\ov c\ov d\ov b\un c}-\tfrac{1}{2}D^{\un b}D^{\ov b}F^{\un c}{}_{\ov c\ov d}G^{\ov c\ov d\ov a\un a}-\tfrac{7}{2}D^{\un b}D_{\ov c}F^{\un a\ov a}{}_{\ov d}G^{\ov b\ov d\ov c\un c}+7D^{\un b}D_{\ov c}F^{\un a\ov b}{}_{\ov d}G^{\ov a\ov d\ov c\un c}-D_{\un d}D^{\un a}F^{\un b\un c}{}_{\un e}G^{\ov a\un d\ov b\un e}+D_{\un d}D^{\un a}F^{\un c\ov b}{}_{\ov c}G^{\ov a\un d\ov c\un b}\big)+F_{\un c\ov c\ov d}\big(F^{\un a}\{F^{\un c\ov a\ov d}\big[-6D_{\un d}D^{\un b}F^{\un d\ov b\ov c}+\tfrac{9}{4}D_{\un d}D^{\un d}F^{\un b\ov b\ov c}\big]+D^{\un c}F_{\un d}{}^{\ov c\ov d}\big[\tfrac{9}{8}D^{\un b}F^{\un d\ov a\ov b}-\tfrac{9}{16}D^{\un d}F^{\un b\ov a\ov b}\big]+D_{\un d}F^{\un d\ov c\ov d}\big[\tfrac{13}{8}D^{\un b}F^{\un c\ov a\ov b}-\tfrac{13}{16}D^{\un c}F^{\un b\ov a\ov b}\big]+3F^{\ov c\un b\un c}D_{\un d}D^{\ov d}F^{\un d\ov a\ov b}+\tfrac{3}{2}F^{\un c\ov a\ov b}D_{\un d}D^{\un b}F^{\un d\ov c\ov d}-3D^{\ov c}F^{\un c\ov a\ov b}D_{\un d}F^{\ov d\un b\un d}\}+F_{\un d}{}^{\ov a\ov b}\{F^{\un c\un d}{}_{\un e}\big[2D^{\un b}D^{\un a}F^{\un e\ov c\ov d}-D^{\un b}D^{\un e}F^{\un a\ov c\ov d}\big]-3F^{\un b\un c}{}_{\un e}D^{\un e}D^{\un a}F^{\un d\ov c\ov d}+4D^{\ov c}F_{\ov e}{}^{\un b\un d}D^{\ov d}F^{\ov e\un a\un c}-\tfrac{3}{8}D^{\un b}F^{\un a\un c\un d}D_{\un e}F^{\un e\ov c\ov d}+\tfrac{1}{8}D^{\un b}F^{\un a\un d}{}_{\un e}D^{\un c}F^{\un e\ov c\ov d}-\tfrac{3}{8}D^{\un c}F^{\un a\ov c\ov d}D_{\un e}F^{\un b\un d\un e}+6D_{\ov e}F^{\ov c\un b\un d}D^{\ov e}F^{\ov d\un a\un c}\}+D^{\ov a}F^{\un c\ov c}{}_{\ov e}\{-4G^{\ov b\ov d\un a\ov e\un b}-20G^{\ov b\ov e\un a\ov d\un b}-16\tilde G^{\ov d\ov e\un b\ov b\un a}-4G^{\un a\ov d\ov e\ov b\un b}-4G^{\un a\ov b\un b\ov d\ov e}\}+F^{\un a}{}_{\un d\un e}\{F^{\un c\ov a\ov d}\big[2D^{\un d}D^{\un b}F^{\un e\ov b\ov c}-\tfrac{3}{4}D^{\un d}D^{\un e}F^{\un b\ov b\ov c}\big]-F^{\ov c\un b\un c}D^{\un d}D^{\ov d}F^{\un e\ov a\ov b}-\tfrac{1}{2}F^{\un c\ov a\ov b}D^{\un d}D^{\un b}F^{\un e\ov c\ov d}\}+D^{\un c}F^{\un a\ov c\ov d}\{\tfrac{3}{4}F^{\un b}{}_{\un d\un e}D^{\un d}F^{\un e\ov a\ov b}+\tfrac{1}{2}F_{\un d}{}^{\ov a}{}_{\ov e}D^{\un b}F^{\un d\ov b\ov e}+\tfrac{3}{4}G^{\ov a\ov b\un b}-\tfrac{3}{4}G^{\ov b\ov a\un b}\}+D_{\un d}F^{\un c\ov b\ov c}\{-3G^{\un b\ov d\ov a\un d\un a}-10G^{\un d\ov d\ov a\un a\un b}-19G^{\un a\ov a\un d\ov d\un b}+6G^{\un d\ov a\un a\ov d\un b}\}+D_{\ov e}F^{\un c\ov a\ov b}\{-\tfrac{11}{2}G^{\ov e\ov d\un a\ov c\un b}-2G^{\un a\ov d\ov c\ov e\un b}+16G^{\un b\ov c\un a\ov d\ov e}-2G^{\un b\ov e\un a\ov d\ov c}\}+G^{\ov b\un c\ov c}{}_{\un d}\{-20D^{\un b}D^{\un a}F^{\un d\ov a\ov d}+4D^{\un b}D^{\un d}F^{\un a\ov a\ov d}+12D^{\un d}D^{\un a}F^{\un b\ov a\ov d}-8D^{\un d}D^{\un b}F^{\un a\ov a\ov d}\}+D_{\un d}F^{\ov c\un a\un d}\{-2F^{\ov d\un b\un c}D_{\un e}F^{\un e\ov a\ov b}+G^{\un b\ov b\ov a\ov d\un c}+G^{\un b\ov d\un c\ov b\ov a}\}+D_{\un d}F^{\un d\ov c\ov d}\{\tfrac{3}{4}G^{\un a\ov b\ov a\un c\un b}-\tfrac{3}{4}G^{\un a\ov b\un c\ov a\un b}+\tfrac{3}{4}G^{\un b\ov b\un c\ov a\un a}\}+G^{\ov c\ov d\ov b}{}_{\un d}\{D^{\un a}D^{\un b}F^{\ov a\un c\un d}+2D^{\un a}D^{\un d}F^{\ov a\un b\un c}+D^{\un b}D^{\un a}F^{\ov a\un c\un d}\}+F^{\un c\ov a\ov b}\{-2D_{\un d}F^{\ov c\un b\un d}D_{\un e}F^{\ov d\un a\un e}-6D_{\ov e}F^{\ov c\un b}{}_{\un d}D^{\ov e}F^{\ov d\un a\un d}\}+D^{\ov a}F_{\ov e}{}^{\un b\un c}\{-4G^{\ov b\ov d\ov c\ov e\un a}-4G^{\ov e\ov d\ov c\ov b\un a}\}+D^{\ov b}F_{\ov e}{}^{\un b\un c}\{2G^{\ov a\ov d\ov c\ov e\un a}+2G^{\ov e\ov d\ov c\ov a\un a}\}+D^{\ov c}F^{\un a\un b}{}_{\un d}\{-2\tilde G^{\ov b\ov a\un d\ov d\un c}-2G^{\un c\ov d\un d\ov b\ov a}\}+D^{\ov d}F^{\un a\un b}{}_{\un d}\{-2G^{\un d\ov b\ov a\ov c\un c}-2G^{\un d\ov c\un c\ov b\ov a}\}+D^{\un c}F_{\un d}{}^{\ov a\ov b}\{\tfrac{19}{8}G^{\un d\ov d\ov c\un b\un a}-2G^{\un a\ov d\un b\ov c\un d}\}+D^{\un c}F_{\un d}{}^{\ov b\ov c}\{26G^{\un d\ov d\ov a\un a\un b}+16G^{\un a\ov a\un d\ov d\un b}\}+D^{\un c}F_{\un d}{}^{\ov c\ov d}\{-\tfrac{1}{4}G^{\un a\ov b\un d\ov a\un b}+\tfrac{1}{4}G^{\un b\ov b\un d\ov a\un a}\}+D_{\un d}F^{\ov a\un c\un d}\{G^{\un b\ov d\ov c\ov b\un a}+G^{\un b\ov b\un a\ov d\ov c}\}+D_{\un d}F^{\ov b\un c\un d}\{-\tfrac{1}{2}G^{\un b\ov d\ov c\ov a\un a}-\tfrac{1}{2}G^{\un b\ov a\un a\ov d\ov c}\}+D_{\un d}F^{\un a\ov a\ov b}\{-G^{\un b\ov d\ov c\un d\un c}-10G^{\un c\ov c\un b\ov d\un d}\}+D_{\un d}F^{\un b\ov a\ov b}\{G^{\un d\ov d\ov c\un a\un c}-2G^{\un d\ov c\un c\ov d\un a}\}+D_{\un d}F^{\un c\ov a\ov b}\{-\tfrac{3}{2}G^{\un b\ov d\ov c\un d\un a}-\tfrac{1}{2}G^{\un d\ov d\ov c\un b\un a}\}+D_{\ov e}F^{\un b\ov a\ov b}\{-8G^{\un c\ov e\ov c\ov d\un a}+8G^{\un c\ov c\un a\ov d\ov e}\}+D^{\un a}D^{\ov a}F_{\un d}{}^{\ov c\ov d}\{-6G^{\ov b\un b\un c\un d}-8\tilde G^{\ov b\un c\un b\un d}\}+D^{\un c}D^{\ov d}F_{\un d}{}^{\ov a\ov b}\{-16G^{\ov c\un b\un a\un d}+2\tilde G^{\ov c\un d\un a\un b}\}+D_{\un d}D^{\ov b}F^{\un b\ov c\ov d}\{6G^{\ov a\un a\un c\un d}+4G^{\ov a\un d\un a\un c}\}+D_{\un d}D^{\ov d}F^{\un c\ov a\ov b}\{8G^{\ov c\un b\un a\un d}-4G^{\ov c\un d\un a\un b}\}+G_{\ov e}{}^{\ov b\ov a\ov d\un c}\{4D^{\ov c}F^{\ov e\un a\un b}+6D^{\ov e}F^{\ov c\un a\un b}\}+G^{\ov a}{}_{\ov e}{}^{\ov d\un c}\{2D^{\ov c}D^{\un a}F^{\un b\ov b\ov e}-4D^{\ov c}D^{\un b}F^{\un a\ov b\ov e}\}+G^{\ov d}{}_{\ov e}{}^{\ov a\un a}\{-2D^{\ov b}D^{\un b}F^{\un c\ov c\ov e}+4D^{\ov b}D^{\un c}F^{\un b\ov c\ov e}\}+G^{\ov d}{}_{\ov e}{}^{\ov b\un a}\{4D^{\ov a}D^{\un b}F^{\un c\ov c\ov e}-8D^{\ov a}D^{\un c}F^{\un b\ov c\ov e}\}+G^{\ov d\ov a\un b}\{2D^{\un a}F^{\un c\ov b\ov c}+2D^{\un c}F^{\un a\ov b\ov c}\}+G^{\ov b\un a\un c}{}_{\un d}\{4D^{\un b}D^{\ov a}F^{\un d\ov c\ov d}-8D^{\un d}D^{\ov a}F^{\un b\ov c\ov d}\}+G^{\ov d\un c\un a}{}_{\un d}\{4D^{\ov c}D^{\un b}F^{\un d\ov a\ov b}-2D^{\ov c}D^{\un d}F^{\un b\ov a\ov b}\}-6F^{\ov d\un b\un c}D_{\ov e}F^{\ov c\un a}{}_{\un d}D^{\ov e}F^{\un d\ov a\ov b}+4D^{\ov a}F^{\un b\un c}{}_{\un d}G^{\ov b\ov d\un a\ov c\un d}-2D^{\ov b}F^{\un b\un c}{}_{\un d}G^{\ov a\ov d\un a\ov c\un d}+10D^{\ov b}F^{\un c\ov c}{}_{\ov e}G^{\ov a\ov e\un a\ov d\un b}+8D^{\ov b}F^{\un c\ov d}{}_{\ov e}\tilde G^{\ov e\ov c\un b\ov a\un a}-4D^{\un a}F^{\un b\ov a}{}_{\ov e}G^{\ov b\ov d\ov c\ov e\un c}-D^{\un a}F^{\un c\ov a\ov b}G^{\ov d\ov c\un b}-4D^{\un a}F^{\un c\ov a\ov d}G^{\ov b\ov c\un b}+40D^{\un c}F_{\un d}{}^{\ov a\ov d}G^{\un b\ov b\ov c\un d\un a}+10D^{\un c}F_{\un d}{}^{\ov b\ov d}G^{\un a\ov a\un b\ov c\un d}+D_{\un d}F^{\ov d\un a\un d}G^{\un c\ov c\un b\ov a\ov b}+3D_{\ov e}F^{\ov a\un a\un c}G^{\ov e\ov d\ov c\ov b\un b}+2D_{\ov e}F^{\un a\ov a\ov b}G^{\ov e\ov d\un c\ov c\un b}-12D_{\ov e}F^{\un c\ov a\ov d}\tilde G^{\ov b\ov c\un b\ov e\un a}+8D^{\un a}D^{\ov a}F^{\un b\ov d}{}_{\ov e}G^{\ov c\ov e\ov b\un c}-8D^{\un b}D^{\ov b}F_{\un d}{}^{\ov c\ov d}G^{\ov a\un d\un a\un c}+4D^{\un b}D^{\ov c}F^{\un a\ov a}{}_{\ov e}G^{\ov b\ov e\ov d\un c}+8D^{\un b}D^{\ov d}F^{\un a\ov b}{}_{\ov e}G^{\ov a\ov e\ov c\un c}-8D^{\un b}D^{\ov d}F_{\un d}{}^{\ov a\ov b}G^{\ov c\un c\un a\un d}+\tfrac{5}{4}D^{\un b}D^{\un a}F_{\un d}{}^{\ov c\ov d}G^{\ov a\un c\ov b\un d}+2D^{\un b}D_{\ov e}F^{\un c\ov b\ov c}G^{\ov a\ov d\ov e\un a}-12D^{\un c}D^{\ov b}F^{\un b\ov d}{}_{\ov e}G^{\ov c\ov e\ov a\un a}+4D_{\un d}D^{\ov a}F^{\un a\ov c\ov d}\tilde G^{\ov b\un c\un b\un d}+4D_{\un d}D^{\ov c}F^{\un a\ov a\ov b}G^{\ov d\un c\un b\un d}-\tfrac{3}{2}D_{\ov e}D^{\un a}F^{\un b\ov b\ov c}G^{\ov a\ov d\ov e\un c}-3D_{\ov e}D^{\un a}F^{\un c\ov b\ov c}G^{\ov a\ov d\ov e\un b}-\tfrac{3}{2}D_{\ov e}D^{\un c}F^{\un a\ov a\ov d}G^{\ov b\ov c\ov e\un b}+3D_{\ov e}D^{\un c}F^{\un b\ov a\ov d}G^{\ov b\ov c\ov e\un a}\big)+F^{\un a}\big(D_{\un c}F_{\un d}{}^{\ov a}{}_{\ov c}\{-3F^{\un b\un c}{}_{\un e}D^{\un e}F^{\un d\ov b\ov c}+\tfrac{3}{2}F^{\un c\un d}{}_{\un e}D^{\un e}F^{\un b\ov b\ov c}+\tfrac{5}{2}F_{\ov d}{}^{\un b\un c}D^{\ov d}F^{\un d\ov b\ov c}-\tfrac{9}{2}F_{\ov d}{}^{\un c\un d}D^{\ov d}F^{\un b\ov b\ov c}+6G^{\un b\ov c\ov b\un c\un d}+3G^{\un c\ov b\ov c\un b\un d}+3G^{\un d\ov c\ov b\un c\un b}+\tfrac{7}{2}G^{\un b\ov b\un c\ov c\un d}-5G^{\un b\ov b\un d\ov c\un c}-G^{\un b\ov c\un c\ov b\un d}-\tfrac{3}{2}G^{\un b\ov c\un d\ov b\un c}-4G^{\un c\ov b\un b\ov c\un d}+3G^{\un c\ov c\un b\ov b\un d}-\tfrac{3}{2}G^{\un c\ov c\un d\ov b\un b}+5G^{\un d\ov b\un b\ov c\un c}+4G^{\un d\ov c\un b\ov b\un c}\}+F_{\ov c}{}^{\un b}{}_{\un c}\{F_{\un d}{}^{\ov a\ov b}\big[-3D_{\un e}D^{\un c}F^{\ov c\un d\un e}-\tfrac{3}{2}D_{\un e}D^{\un e}F^{\ov c\un c\un d}\big]+D_{\un d}F_{\un e}{}^{\ov a\ov b}\big[3D^{\un c}F^{\ov c\un d\un e}-3D^{\un d}F^{\ov c\un c\un e}\big]+D_{\ov d}F_{\un d}{}^{\ov a\ov b}\big[2D^{\un c}F^{\un d\ov c\ov d}+2D^{\un d}F^{\un c\ov c\ov d}\big]-\tfrac{3}{2}F^{\ov c\un c}{}_{\un d}D_{\un e}D^{\un e}F^{\un d\ov a\ov b}-3F^{\ov c}{}_{\un d\un e}D^{\un e}D^{\un c}F^{\un d\ov a\ov b}+\tfrac{5}{2}F_{\un d}{}^{\ov a}{}_{\ov d}D^{\un c}D^{\ov c}F^{\un d\ov b\ov d}-6D^{\ov c}F^{\un c\ov a}{}_{\ov d}D_{\un d}F^{\un d\ov b\ov d}+3D^{\ov c}F^{\un c\ov b}{}_{\ov d}D_{\un d}F^{\un d\ov a\ov d}-3D^{\ov c}F_{\un d}{}^{\ov a\ov b}D_{\un e}F^{\un c\un d\un e}+\tfrac{5}{2}D^{\ov c}F_{\un d}{}^{\ov a}{}_{\ov d}D^{\un c}F^{\un d\ov b\ov d}-3D^{\un c}F_{\un d}{}^{\ov a\ov b}D_{\un e}F^{\ov c\un d\un e}\}+D_{\un c}F_{\un d}{}^{\ov b}{}_{\ov c}\{9F_{\ov d}{}^{\un c\un d}D^{\ov d}F^{\un b\ov a\ov c}-3G^{\un b\ov c\ov a\un c\un d}+3G^{\un d\ov a\ov c\un c\un b}-\tfrac{5}{2}G^{\un b\ov a\un c\ov c\un d}+5G^{\un b\ov a\un d\ov c\un c}+5G^{\un b\ov c\un c\ov a\un d}+4G^{\un c\ov a\un b\ov c\un d}-3G^{\un c\ov a\un d\ov c\un b}-6G^{\un d\ov a\un b\ov c\un c}\}+G^{\ov b}{}_{\un c\ov c\un d}\{-\tfrac{1}{2}D^{\un b}D^{\un c}F^{\un d\ov a\ov c}+2D^{\un b}D^{\un d}F^{\un c\ov a\ov c}+3D^{\un c}D^{\un b}F^{\un d\ov a\ov c}-5D^{\un c}D^{\un d}F^{\un b\ov a\ov c}-3D^{\un d}D^{\un b}F^{\un c\ov a\ov c}+D^{\un d}D^{\un c}F^{\un b\ov a\ov c}\}+F_{\un c}{}^{\ov a}{}_{\ov c}\{F^{\un c}{}_{\un d\un e}\big[6D^{\un d}D^{\un b}F^{\un e\ov b\ov c}-\tfrac{3}{2}D^{\un d}D^{\un e}F^{\un b\ov b\ov c}\big]-3D^{\un b}F^{\un c\ov c}{}_{\ov d}D_{\un d}F^{\un d\ov b\ov d}+\tfrac{15}{2}D^{\un b}F_{\un d}{}^{\ov b}{}_{\ov d}D^{\un d}F^{\un c\ov c\ov d}+\tfrac{9}{2}D_{\un d}F_{\ov d}{}^{\un b\un d}D^{\ov d}F^{\un c\ov b\ov c}\}+D^{\ov a}F_{\un c\ov c\ov d}\{-D^{\ov b}F^{\un c\ov c\ov d}F^{\un b}+G^{\un c\ov d\ov c\ov b\un b}+G^{\un b\ov b\un c\ov d\ov c}+G^{\un c\ov b\un b\ov d\ov c}\}+D_{\un c}F_{\un d}{}^{\ov a\ov b}\{G^{\un b\un c\un d}-G^{\un c\un b\un d}-\tfrac{3}{8}G^{\un c\un d\un b}+G^{\un d\un b\un c}\}+D^{\ov b}F_{\un c\ov c\ov d}\{-2G^{\un c\ov d\ov c\ov a\un b}+G^{\un b\ov a\un c\ov d\ov c}-2G^{\un c\ov a\un b\ov d\ov c}\}+D_{\un c}F^{\un c}{}_{\un d\un e}\{-3G^{\un b\ov a\un d\ov b\un e}+6G^{\un b\ov b\un d\ov a\un e}-\tfrac{3}{2}G^{\un d\ov b\un b\ov a\un e}\}+D_{\un c}F_{\un d\ov c\ov d}\{-\tfrac{3}{2}F^{\ov a\un c\un d}D^{\ov b}F^{\un b\ov c\ov d}+3F^{\ov b\un c\un d}D^{\ov a}F^{\un b\ov c\ov d}+F^{\un d\ov a\ov b}D^{\un b}F^{\un c\ov c\ov d}\}+D_{\ov c}F_{\un c}{}^{\ov a}{}_{\ov d}\{-2D^{\ov c}F^{\un c\ov b\ov d}F^{\un b}-2G^{\un b\ov b\ov d\ov c\un c}-2G^{\un b\ov c\un c\ov b\ov d}\}+D_{\un c}D_{\ov c}F_{\un d}{}^{\ov a\ov b}\{4G^{\ov c\un c\un b\un d}-2G^{\ov c\un d\un b\un c}+3\tilde G^{\ov c\un b\un c\un d}\}+D^{\un b}F_{\un c}{}^{\ov a}{}_{\ov c}\{3G^{\ov b\ov c\un c}-3G^{\ov c\ov b\un c}\}+D^{\un b}F_{\un c}{}^{\ov b}{}_{\ov c}\{-6G^{\ov a\ov c\un c}+9G^{\ov c\ov a\un c}\}+D^{\un b}F_{\un c\un d\un e}\{-3G^{\un c\ov a\un d\ov b\un e}-3G^{\un c\ov b\un e\ov a\un d}\}+D_{\un c}F^{\un b\ov a}{}_{\ov c}\{-9G^{\ov b\ov c\un c}+3G^{\ov c\ov b\un c}\}+D_{\ov c}F_{\un c}{}^{\ov b}{}_{\ov d}\{2G^{\un b\ov d\ov a\ov c\un c}+2G^{\un b\ov c\un c\ov d\ov a}\}+D_{\un c}D^{\un c}F_{\un d}{}^{\ov a}{}_{\ov c}\{-\tfrac{15}{4}G^{\ov b\un b\ov c\un d}+3G^{\ov b\un d\ov c\un b}\}+D_{\un c}D_{\un d}F^{\un c\ov a}{}_{\ov c}\{6G^{\ov b\un b\ov c\un d}-3G^{\ov b\un d\ov c\un b}\}+D_{\un c}D_{\un d}F^{\un c\ov b}{}_{\ov c}\{-9G^{\ov a\un b\ov c\un d}-3G^{\ov a\un d\ov c\un b}\}+G^{\ov b}{}_{\ov c\ov d\un c}\{-2D^{\un b}D^{\ov d}F^{\un c\ov a\ov c}+5D^{\un c}D^{\ov d}F^{\un b\ov a\ov c}\}+G_{\ov c\ov d}{}^{\ov b}{}_{\un c}\{-D^{\un b}D^{\ov a}F^{\un c\ov c\ov d}+2D^{\un c}D^{\ov a}F^{\un b\ov c\ov d}\}+G^{\un b}{}_{\un c}\{\tfrac{3}{2}D_{\un d}D^{\un c}F^{\un d\ov a\ov b}-\tfrac{15}{16}D_{\un d}D^{\un d}F^{\un c\ov a\ov b}\}+G_{\un c\un d}\{\tfrac{7}{8}D^{\un c}D^{\un b}F^{\un d\ov a\ov b}-\tfrac{7}{16}D^{\un c}D^{\un d}F^{\un b\ov a\ov b}\}+\tfrac{9}{16}F^{\un b}{}_{\ov c\ov d}F_{\un c}{}^{\ov a\ov b}D_{\un d}D^{\un d}F^{\un c\ov c\ov d}-D^{\un b}F_{\un c\ov c\ov d}G^{\ov a\ov d\ov c\ov b\un c}+\tfrac{3}{2}D_{\un c}F^{\ov a}{}_{\un d}{}^{\un c}G^{\ov b\un b\un d}-3D_{\un c}F^{\ov b}{}_{\un d}{}^{\un c}G^{\ov a\un b\un d}+6D_{\un c}F^{\un b\ov b}{}_{\ov c}G^{\ov a\ov c\un c}+3D_{\un c}F^{\un b}{}_{\un d\un e}G^{\un c\ov a\un d\ov b\un e}-6D_{\un c}F^{\un c}{}_{\ov c\ov d}G^{\ov d\ov a\ov b\ov c\un b}-9D_{\un c}F_{\ov c\un d}{}^{\un c}G^{\ov c\ov a\un b\ov b\un d}-2D^{\un b}D_{\ov c}F_{\un c}{}^{\ov b}{}_{\ov d}G^{\ov a\ov d\ov c\un c}-\tfrac{3}{2}D_{\un c}D^{\ov a}F^{\un c}{}_{\ov c\ov d}G^{\ov c\ov d\ov b\un b}-D_{\un c}D^{\ov b}F^{\un b}{}_{\ov c\ov d}G^{\ov c\ov d\ov a\un c}+3D_{\un c}D^{\ov b}F^{\un c}{}_{\ov c\ov d}G^{\ov c\ov d\ov a\un b}-3D_{\un c}D^{\un b}F^{\un c}{}_{\un d\un e}G^{\ov a\un d\ov b\un e}+7D_{\un c}D^{\un b}F_{\un d}{}^{\ov b}{}_{\ov c}G^{\ov a\un d\ov c\un c}+\tfrac{9}{2}D_{\un c}D^{\un c}F_{\un d}{}^{\ov b}{}_{\ov c}G^{\ov a\un b\ov c\un d}\big)+F^{\un a}{}_{\un c\un d}\big(F_{\ov c}{}^{\un b}{}_{\un e}\{F_{\un f}{}^{\ov a\ov b}\big[\tfrac{1}{2}D^{\un c}D^{\un d}F^{\ov c\un e\un f}-D^{\un c}D^{\un e}F^{\ov c\un d\un f}\big]+\tfrac{1}{2}F^{\ov c\un e}{}_{\un f}D^{\un c}D^{\un d}F^{\un f\ov a\ov b}+2D^{\ov c}F^{\un e\ov a}{}_{\ov d}D^{\un c}F^{\un d\ov b\ov d}-D^{\ov c}F^{\un e\ov b}{}_{\ov d}D^{\un c}F^{\un d\ov a\ov d}+D^{\ov c}F_{\un f}{}^{\ov a\ov b}D^{\un c}F^{\un d\un e\un f}-D^{\un c}F^{\ov c\un d}{}_{\un f}D^{\un e}F^{\un f\ov a\ov b}-D^{\un c}F_{\un f}{}^{\ov a\ov b}D^{\un e}F^{\ov c\un d\un f}\}+D^{\un b}F_{\un e}{}^{\ov a}{}_{\ov c}\{G^{\un c\ov b\ov c\un d\un e}-G^{\un c\ov b\un d\ov c\un e}+G^{\un c\ov b\un e\ov c\un d}+G^{\un c\ov c\un d\ov b\un e}-G^{\un c\ov c\un e\ov b\un d}\}+D^{\un c}F_{\un e}{}^{\ov a}{}_{\ov c}\{\tfrac{1}{2}F^{\un b\un d}{}_{\un f}D^{\un f}F^{\un e\ov b\ov c}-4G^{\un e\ov c\ov b\un d\un b}+G^{\un b\ov b\un e\ov c\un d}+\tfrac{15}{2}G^{\un d\ov b\un b\ov c\un e}+3G^{\un e\ov b\un b\ov c\un d}\}+D^{\un c}F_{\un e}{}^{\ov b}{}_{\ov c}\{-\tfrac{1}{2}F^{\un b\un d}{}_{\un f}D^{\un f}F^{\un e\ov a\ov c}-G^{\un e\ov a\ov c\un d\un b}-G^{\un d\ov a\un b\ov c\un e}+G^{\un d\ov a\un e\ov c\un b}-3G^{\un e\ov a\un b\ov c\un d}\}+G^{\un d}{}_{\un e}\{-\tfrac{1}{8}D^{\un c}D^{\un b}F^{\un e\ov a\ov b}-\tfrac{23}{16}D^{\un c}D^{\un e}F^{\un b\ov a\ov b}+2D^{\un e}D^{\un b}F^{\un c\ov a\ov b}-D^{\un e}D^{\un c}F^{\un b\ov a\ov b}\}+F^{\un c}{}_{\un e\un f}\{F^{\un d\ov a}{}_{\ov c}\big[-2D^{\un e}D^{\un b}F^{\un f\ov b\ov c}+D^{\un e}D^{\un f}F^{\un b\ov b\ov c}\big]-\tfrac{1}{2}D^{\un d}F^{\un b\ov b}{}_{\ov c}D^{\un e}F^{\un f\ov a\ov c}\}+D^{\ov a}F^{\un d}{}_{\ov c\ov d}\{4F^{\un b\un c}{}_{\un e}D^{\ov b}F^{\un e\ov c\ov d}-20G^{\ov b\ov c\un b\ov d\un c}-8\tilde G^{\ov d\ov c\un c\ov b\un b}\}+D^{\un c}F^{\un d}{}_{\un e\un f}\{G^{\un b\ov a\un e\ov b\un f}-2G^{\un b\ov b\un e\ov a\un f}+\tfrac{1}{2}G^{\un e\ov b\un b\ov a\un f}\}+D^{\un d}F_{\un e}{}^{\ov a}{}_{\ov c}\{G^{\un c\ov b\ov c\un e\un b}-G^{\un c\ov c\un b\ov b\un e}+2G^{\un c\ov c\un e\ov b\un b}\}+G^{\ov a}{}_{\un e\ov c}{}^{\un d}\{-4D^{\un b}D^{\un e}F^{\un c\ov b\ov c}-D^{\un c}D^{\un b}F^{\un e\ov b\ov c}-D^{\un c}D^{\un e}F^{\un b\ov b\ov c}\}+F^{\un d}{}_{\un e\un f}F^{\un f\ov a}{}_{\ov c}\big[-2D^{\un c}D^{\un b}F^{\un e\ov b\ov c}+\tfrac{1}{2}D^{\un c}D^{\un e}F^{\un b\ov b\ov c}\big]+F_{\un e}{}^{\ov a\ov b}\{-\tfrac{3}{16}F^{\un b}{}_{\ov c\ov d}D^{\un c}D^{\un d}F^{\un e\ov c\ov d}+\tfrac{9}{16}D^{\un c}F^{\un b}{}_{\ov c\ov d}D^{\un d}F^{\un e\ov c\ov d}\}+D^{\ov a}F^{\un c}{}_{\ov c\ov d}\{-16G^{\ov b\ov c\un d\ov d\un b}-8\tilde G^{\ov d\ov c\un b\ov b\un d}\}+D^{\ov b}F^{\un b}{}_{\ov c\ov d}\{8\tilde G^{\ov d\ov c\un c\ov a\un d}-\tfrac{1}{2}G^{\un c\ov a\un d\ov d\ov c}\}+D^{\un b}F^{\un d}{}_{\un e\un f}\{G^{\un c\ov a\un e\ov b\un f}+G^{\un c\ov b\un f\ov a\un e}\}+D^{\un b}F_{\un e}{}^{\ov b}{}_{\ov c}\{-2G^{\un c\ov a\ov c\un d\un e}+4G^{\un c\ov a\un d\ov c\un e}\}+D^{\un c}F_{\un e}{}^{\ov a\ov b}\{\tfrac{7}{8}G^{\un d\un b\un e}-\tfrac{1}{2}G^{\un d\un e\un b}\}+D_{\un e}F^{\un b\ov a}{}_{\ov c}\{3G^{\un c\ov b\un d\ov c\un e}-3G^{\un c\ov c\un e\ov b\un d}\}+D_{\un e}F^{\un b\un c}{}_{\un f}\{-2G^{\un e\ov b\un f\ov a\un d}+2G^{\un f\ov b\un e\ov a\un d}\}+D_{\ov c}F^{\un b\ov b}{}_{\ov d}\{-34G^{\ov c\ov d\un d\ov a\un c}+\tfrac{3}{2}G^{\un c\ov c\un d\ov a\ov d}\}+D_{\ov c}F^{\un d\ov b}{}_{\ov d}\{14G^{\ov c\ov d\un c\ov a\un b}-24\tilde G^{\ov d\ov a\un c\ov c\un b}\}+D^{\un c}D^{\un d}F_{\un e}{}^{\ov a}{}_{\ov c}\{\tfrac{5}{4}G^{\ov b\un b\ov c\un e}-G^{\ov b\un e\ov c\un b}\}+D^{\un c}D_{\un e}F^{\un d\ov a}{}_{\ov c}\{-2G^{\ov b\un b\ov c\un e}+G^{\ov b\un e\ov c\un b}\}+D^{\un c}D_{\un e}F^{\un d\ov b}{}_{\ov c}\{3G^{\ov a\un b\ov c\un e}+G^{\ov a\un e\ov c\un b}\}+D^{\un c}D_{\ov c}F_{\un e}{}^{\ov a\ov b}\{8G^{\ov c\un e\un b\un d}-\tilde G^{\ov c\un b\un d\un e}\}+G^{\ov b}{}_{\un e\ov c}{}^{\un d}\{4D^{\un b}D^{\un e}F^{\un c\ov a\ov c}+D^{\un c}D^{\un e}F^{\un b\ov a\ov c}\}+G^{\un b}{}_{\un e}\{\tfrac{5}{16}D^{\un c}D^{\un d}F^{\un e\ov a\ov b}-\tfrac{1}{2}D^{\un c}D^{\un e}F^{\un d\ov a\ov b}\}-\tfrac{1}{4}F^{\un d\ov a\ov b}D^{\un c}F^{\un b}{}_{\ov c\ov d}D_{\un e}F^{\un e\ov c\ov d}+D^{\ov a}F^{\un b}{}_{\ov c\ov d}G^{\un c\ov b\un d\ov d\ov c}+8D^{\ov b}F^{\un d}{}_{\ov c\ov d}\tilde G^{\ov d\ov c\un b\ov a\un c}+2D^{\un c}F^{\un b\ov b}{}_{\ov c}G^{\ov c\ov a\un d}-D^{\un c}F^{\un b}{}_{\un e\un f}G^{\un d\ov a\un e\ov b\un f}+2D^{\un c}F^{\un d\ov b}{}_{\ov c}G^{\ov c\ov a\un b}+2D^{\un c}F^{\un d}{}_{\ov c\ov d}G^{\ov d\ov a\ov b\ov c\un b}-\tfrac{3}{2}D^{\un d}F_{\un e}{}^{\ov b}{}_{\ov c}G^{\un c\ov c\un e\ov a\un b}+\tfrac{3}{16}D_{\un e}F^{\un b\ov a\ov b}G^{\un c\un d\un e}+\tfrac{1}{2}D_{\un e}F^{\un b\ov b}{}_{\ov c}G^{\un c\ov a\ov c\un d\un e}+2D_{\un e}F^{\un b\un c\un e}G^{\ov b\ov a\un d}-3D_{\un e}F^{\un b\un d}{}_{\un f}G^{\un c\ov a\un e\ov b\un f}-3D_{\ov c}F^{\un b\ov a}{}_{\ov d}G^{\un c\ov c\un d\ov b\ov d}+2D_{\ov c}F^{\un b\un c}{}_{\un e}G^{\ov c\ov b\un e\ov a\un d}-28D_{\ov c}F^{\un c\ov b}{}_{\ov d}G^{\ov c\ov d\un b\ov a\un d}-5D_{\ov c}F^{\un d\ov a\ov b}G^{\ov c\un b\un c}+\tfrac{1}{2}D^{\un c}D^{\ov a}F^{\un d}{}_{\ov c\ov d}G^{\ov c\ov d\ov b\un b}-D^{\un c}D^{\ov b}F^{\un d}{}_{\ov c\ov d}G^{\ov c\ov d\ov a\un b}+D^{\un c}D^{\un b}F^{\un d}{}_{\un e\un f}G^{\ov a\un e\ov b\un f}-\tfrac{3}{2}D^{\un c}D^{\un d}F_{\un e}{}^{\ov b}{}_{\ov c}G^{\ov a\un b\ov c\un e}-20D_{\un e}D_{\ov c}F^{\un c\ov a\ov b}G^{\ov c\un e\un b\un d}\big)+F_{\ov c\un c\un d}\big(D^{\ov c}F_{\ov d}{}^{\un b\un c}\{\tfrac{3}{2}F^{\ov d\un d}{}_{\un e}D^{\un e}F^{\un a\ov a\ov b}-\tfrac{3}{2}F_{\un e}{}^{\ov a\ov b}D^{\ov d}F^{\un a\un d\un e}+10G^{\un a\ov b\ov a\ov d\un d}-7G^{\un a\ov d\un d\ov a\ov b}-\tfrac{3}{2}G^{\un d\ov d\un a\ov b\ov a}\}+D_{\un e}F^{\un a\un b\un c}\{-2\tilde G^{\ov a\ov b\un e\ov c\un d}+G^{\un d\ov b\ov a\ov c\un e}-G^{\un e\ov b\ov a\ov c\un d}-G^{\un d\ov c\un e\ov a\ov b}+G^{\un e\ov c\un d\ov a\ov b}\}+D^{\un d}F^{\un a\ov a}{}_{\ov d}\{F^{\ov c\un c}{}_{\un e}D^{\un e}F^{\un b\ov b\ov d}-\tfrac{17}{2}G^{\ov c\ov b\un c\ov d\un b}+\tfrac{23}{4}G^{\ov c\ov d\un c\ov b\un b}-6G^{\un b\ov b\ov d\ov c\un c}\}+G^{\ov a}{}_{\ov d}{}^{\ov c\un c}\{-10D^{\un a}D^{\un b}F^{\un d\ov b\ov d}+4D^{\un a}D^{\un d}F^{\un b\ov b\ov d}-D^{\un d}D^{\un a}F^{\un b\ov b\ov d}+2D^{\un d}D^{\un b}F^{\un a\ov b\ov d}\}+F_{\un e}{}^{\ov a\ov b}\{4F_{\ov d}{}^{\un b\un c}D^{\un e}D^{\ov c}F^{\ov d\un a\un d}+D^{\un d}F^{\un a\un c\un e}D_{\un f}F^{\ov c\un b\un f}+D_{\ov d}F^{\ov c\un b\un d}D^{\ov d}F^{\un a\un c\un e}\}+G^{\ov a\ov b}{}_{\ov d}{}^{\un d}\{\tfrac{3}{2}D^{\ov c}D^{\ov d}F^{\un a\un b\un c}+3D^{\ov c}D^{\un a}F^{\ov d\un b\un c}+\tfrac{3}{2}D^{\ov c}D^{\un c}F^{\ov d\un a\un b}\}+D^{\ov c}F^{\un c\ov a\ov b}\{2G^{\un b\un a\un d}-\tfrac{9}{16}G^{\un d\un a\un b}\}+D^{\ov c}F^{\un c\ov a}{}_{\ov d}\{-3G^{\un d\ov b\ov d\un a\un b}-\tfrac{3}{2}G^{\un d\ov d\un a\ov b\un b}\}+D^{\un b}F^{\ov c\un d}{}_{\un e}\{8G^{\un a\ov a\un e\ov b\un c}-2G^{\un e\ov a\un a\ov b\un c}\}+D^{\un c}F^{\un a\ov a}{}_{\ov d}\{-2\tilde G^{\ov b\ov d\un b\ov c\un d}+2G^{\un b\ov c\un d\ov b\ov d}\}+D^{\ov c}D_{\ov d}F^{\un c\ov a\ov b}\{-14G^{\ov d\un b\un a\un d}+\tfrac{3}{2}\tilde G^{\ov d\un d\un a\un b}\}+G^{\ov b\un a}{}_{\ov d}{}^{\un c}\{-12D^{\un b}D^{\ov c}F^{\un d\ov a\ov d}+24D^{\un d}D^{\ov c}F^{\un b\ov a\ov d}\}+G^{\ov c\un d\un b}{}_{\un e}\{6D^{\un e}D^{\un a}F^{\un c\ov a\ov b}-2D^{\un e}D^{\un c}F^{\un a\ov a\ov b}\}+\tilde G^{\ov c\un a\un d}{}_{\un e}\{-2D^{\un e}D^{\un b}F^{\un c\ov a\ov b}+\tfrac{1}{2}D^{\un e}D^{\un c}F^{\un b\ov a\ov b}\}+2F_{\ov d}{}^{\un b}{}_{\un e}D^{\un c}F^{\un a\ov a\ov b}D^{\un e}F^{\un d\ov c\ov d}+2D^{\ov c}F^{\un a\ov a\ov b}G^{\un d\un b\un c}-3D^{\ov c}F^{\un b\un c}{}_{\un e}G^{\un d\ov a\un a\ov b\un e}+3D^{\ov c}F^{\un c\ov b}{}_{\ov d}G^{\un d\ov d\un a\ov a\un b}+4D^{\un a}F^{\ov c\un d}{}_{\un e}G^{\un b\ov a\un e\ov b\un c}-7D^{\un a}F^{\un b\un d}{}_{\un e}G^{\ov c\ov a\un c\ov b\un e}+6D^{\un a}F^{\un d\ov a\ov c}G^{\ov b\un b\un c}+\tfrac{13}{16}D^{\un d}F^{\un a\ov a\ov b}G^{\ov c\un c\un b}+4D_{\un e}F^{\ov c\un a\un e}G^{\un d\ov b\un c\ov a\un b}-4D_{\un e}F^{\ov c\un b\un e}G^{\un d\ov b\un c\ov a\un a}-8D_{\ov d}F^{\ov c\un b\un d}\tilde G^{\ov b\ov a\un c\ov d\un a}+3D_{\ov d}F^{\un a\un b\un c}G^{\ov c\ov b\ov a\ov d\un d}-3D_{\ov d}F^{\un a\un b\un d}G^{\ov d\ov b\ov a\ov c\un c}+2D^{\un b}D^{\un a}F^{\un c\ov b}{}_{\ov d}G^{\ov a\ov d\ov c\un d}-2D^{\un b}D_{\un e}F^{\un c\ov a\ov b}G^{\ov c\un d\un a\un e}-18D^{\un d}D^{\ov c}F^{\un a\ov a}{}_{\ov d}G^{\ov b\un b\ov d\un c}+2D^{\un d}D^{\ov c}F^{\un b\ov a\ov b}G^{\un a\un c}-4D^{\un d}D^{\ov c}F_{\ov d}{}^{\un a\un b}G^{\ov a\ov b\ov d\un c}+4D_{\un e}D^{\un a}F^{\ov c\un b\un d}G^{\ov a\un c\ov b\un e}\big)+F_{\un c}{}^{\ov a\ov b}\big(G_{\ov c\un d}{}^{\un b}{}_{\un e}\{4D^{\un c}D^{\un d}F^{\ov c\un a\un e}-2D^{\un c}D^{\un e}F^{\ov c\un a\un d}-2D^{\un d}D^{\ov c}F^{\un a\un c\un e}-4D^{\un d}D^{\un a}F^{\ov c\un c\un e}-2D^{\un d}D^{\un e}F^{\ov c\un a\un c}+2D^{\un e}D^{\ov c}F^{\un a\un c\un d}\}+F_{\ov c}{}^{\un b}{}_{\un d}\{-2D^{\un d}F^{\un c\ov c}{}_{\ov d}D_{\un e}F^{\ov d\un a\un e}+2D^{\un d}F_{\un e}{}^{\ov c}{}_{\ov d}D^{\ov d}F^{\un a\un c\un e}-2D_{\un e}F^{\ov c\un a\un e}D_{\un f}F^{\un c\un d\un f}-2D_{\ov d}F^{\ov c\un a}{}_{\un e}D^{\ov d}F^{\un c\un d\un e}+6D_{\ov d}F^{\un d\ov c}{}_{\ov e}D^{\ov d}F^{\ov e\un a\un c}\}+F^{\un b\un c}{}_{\un d}\{D^{\un d}F_{\un e\ov c\ov d}\big[D^{\un a}F^{\un e\ov c\ov d}-\tfrac{3}{4}D^{\un e}F^{\un a\ov c\ov d}\big]+D_{\un e}F_{\ov c}{}^{\un a\un e}D_{\un f}F^{\ov c\un d\un f}+D_{\ov c}F_{\ov d}{}^{\un a}{}_{\un e}D^{\ov c}F^{\ov d\un d\un e}\}+D_{\un d}F^{\un a\un c}{}_{\un e}\{\tfrac{13}{8}G^{\un b\un d\un e}+\tfrac{7}{8}G^{\un b\un e\un d}-\tfrac{3}{2}G^{\un d\un b\un e}\}+D_{\un d}F^{\un b\un c}{}_{\un e}\{\tfrac{3}{8}G^{\un d\un e\un a}+\tfrac{3}{8}G^{\un e\un a\un d}-\tfrac{3}{8}G^{\un e\un d\un a}\}+D_{\ov c}F^{\un c}{}_{\ov d\ov e}\{-\tfrac{23}{8}F^{\un a\un b}{}_{\un d}D^{\ov c}F^{\un d\ov d\ov e}+2\tilde G^{\ov e\ov d\un b\ov c\un a}-2G^{\un a\ov e\ov d\ov c\un b}\}+\tilde G_{\ov c}{}^{\un a}{}_{\un d\un e}\{\tfrac{1}{2}D^{\un d}D^{\ov c}F^{\un b\un c\un e}+D^{\un d}D^{\un b}F^{\ov c\un c\un e}+\tfrac{1}{2}D^{\un d}D^{\un e}F^{\ov c\un b\un c}\}+D^{\un b}F^{\un a}{}_{\un d\un e}\{2G^{\un c\un d\un e}-\tfrac{3}{2}G^{\un d\un c\un e}\}+D^{\un c}F_{\un d\ov c\ov d}\{6G^{\un b\ov c\un a\ov d\un d}+7G^{\un d\ov c\un a\ov d\un b}\}+D_{\un d}F^{\un b}{}_{\ov c\ov d}\{-\tfrac{1}{2}G^{\un c\ov d\ov c\un d\un a}-\tfrac{17}{8}G^{\un d\ov d\ov c\un c\un a}\}+D_{\un d}F^{\un d}{}_{\ov c\ov d}\{-\tfrac{5}{8}F^{\un a\ov c\ov d}D_{\un e}F^{\un b\un c\un e}-\tfrac{1}{4}G^{\un a\ov d\ov c\un c\un b}\}+D_{\ov c}F_{\ov d}{}^{\un a}{}_{\un d}\{-4F^{\un b\ov c}{}_{\ov e}D^{\ov e}F^{\ov d\un c\un d}+6F^{\un c\un d}{}_{\un e}D^{\ov c}F^{\ov d\un b\un e}\}+G_{\ov c}{}^{\un c}{}_{\ov d\un d}\{-2D^{\un b}D^{\un a}F^{\un d\ov c\ov d}-2D^{\un b}D^{\un d}F^{\un a\ov c\ov d}\}+\tfrac{1}{2}F^{\un b}{}_{\un d\un e}D^{\un a}F^{\un c}{}_{\ov c\ov d}D^{\un d}F^{\un e\ov c\ov d}+D^{\un a}F^{\un b}{}_{\ov c\ov d}G^{\ov d\ov c\un c}-2D^{\un a}F_{\un d\ov c\ov d}G^{\un c\ov d\un d\ov c\un b}+\tfrac{11}{4}D^{\un b}F_{\un d\ov c\ov d}G^{\un d\ov d\ov c\un c\un a}-8D_{\un d}F^{\un a}{}_{\ov c\ov d}G^{\un c\ov c\un b\ov d\un d}+\tfrac{1}{2}D_{\un d}F^{\un b\un d}{}_{\un e}G^{\un a\un c\un e}-\tfrac{5}{2}D_{\un d}F^{\un c}{}_{\ov c\ov d}G^{\un d\ov c\un a\ov d\un b}-\tfrac{1}{2}D_{\ov c}F^{\un a\un b}{}_{\un d}G^{\ov c\un c\un d}+\tfrac{5}{8}D_{\ov c}F^{\un a\un c}{}_{\un d}G^{\ov c\un d\un b}+\tfrac{11}{2}D_{\ov c}F^{\un b}{}_{\ov d\ov e}G^{\ov c\ov e\un a\ov d\un c}+2D^{\un b}D_{\ov c}F^{\un a}{}_{\ov d\ov e}G^{\ov d\ov e\ov c\un c}-6D_{\un d}D^{\un a}F^{\un c}{}_{\ov c\ov d}G^{\ov c\un b\ov d\un d}-2D_{\un d}D^{\un a}F_{\ov c}{}^{\un b}{}_{\un e}G^{\ov c\un e\un c\un d}+2D_{\un d}D_{\un e}F_{\ov c}{}^{\un b\un c}G^{\ov c\un e\un a\un d}\big)+F^{\un a\un b}{}_{\un c}\big(D_{\un d}F_{\ov c}{}^{\un c}{}_{\un e}\{4G^{\ov c\ov a\un e\ov b\un d}-2\tilde G^{\ov a\ov b\un d\ov c\un e}+2\tilde G^{\ov a\ov b\un e\ov c\un d}-G^{\un d\ov b\ov a\ov c\un e}+G^{\un e\ov b\ov a\ov c\un d}-G^{\un d\ov c\un e\ov b\ov a}+G^{\un e\ov c\un d\ov b\ov a}\}+D_{\un d}F_{\un e}{}^{\ov b}{}_{\ov c}\{F^{\un c\un d}{}_{\un f}D^{\un f}F^{\un e\ov a\ov c}+G^{\un c\ov a\ov c\un d\un e}-\tfrac{15}{2}G^{\un c\ov a\un d\ov c\un e}-14G^{\un c\ov c\un d\ov a\un e}-2G^{\un d\ov c\un e\ov a\un c}+2G^{\un e\ov c\un d\ov a\un c}\}+D_{\ov c}F_{\un d}{}^{\ov b}{}_{\ov d}\{14G^{\ov c\ov d\un d\ov a\un c}-24\tilde G^{\ov d\ov a\un c\ov c\un d}-15G^{\un c\ov a\ov d\ov c\un d}+12G^{\un c\ov c\un d\ov d\ov a}-24G^{\un d\ov c\un c\ov d\ov a}\}+D^{\ov b}F_{\un d\ov c\ov d}\{-4F^{\un c\un d}{}_{\un e}D^{\ov a}F^{\un e\ov c\ov d}-8G^{\ov a\ov c\un d\ov d\un c}+4G^{\un c\ov a\un d\ov d\ov c}-8G^{\un d\ov a\un c\ov d\ov c}\}+G^{\ov a}{}_{\un d\ov c\un e}\{\tfrac{13}{2}D^{\un c}D^{\un d}F^{\un e\ov b\ov c}-12D^{\un c}D^{\un e}F^{\un d\ov b\ov c}-4D^{\un e}D^{\un c}F^{\un d\ov b\ov c}+4D^{\un e}D^{\un d}F^{\un c\ov b\ov c}\}+D_{\un d}F_{\un e}{}^{\ov a}{}_{\ov c}\{-4G^{\un e\ov c\ov b\un c\un d}-16G^{\un c\ov b\un e\ov c\un d}-\tfrac{33}{2}G^{\un c\ov c\un e\ov b\un d}\}+D^{\ov a}F_{\un d\ov c\ov d}\{16G^{\ov b\ov d\un c\ov c\un d}-4\tilde G^{\ov d\ov c\un d\ov b\un c}\}+D_{\ov c}F_{\ov d}{}^{\un c}{}_{\un d}\{G^{\ov c\ov b\ov a\ov d\un d}+\tfrac{3}{2}G^{\ov d\ov b\ov a\ov c\un d}\}+D_{\un d}D_{\ov c}F_{\un e}{}^{\ov a\ov b}\{-2G^{\ov c\un e\un c\un d}+\tfrac{1}{2}\tilde G^{\ov c\un c\un d\un e}\}+G^{\ov a}{}_{\ov c\ov d\un d}\{3D^{\ov d}D^{\un c}F^{\un d\ov b\ov c}-3D^{\ov d}D^{\un d}F^{\un c\ov b\ov c}\}+G^{\ov b}{}_{\ov c\ov d\un d}\{-12D^{\un c}D^{\ov d}F^{\un d\ov a\ov c}+24D^{\un d}D^{\ov d}F^{\un c\ov a\ov c}\}+G_{\ov c\ov d}{}^{\ov b}{}_{\un d}\{-4D^{\un c}D^{\ov a}F^{\un d\ov c\ov d}+8D^{\un d}D^{\ov a}F^{\un c\ov c\ov d}\}+G^{\ov b}{}_{\un d\ov c\un e}\{6D^{\un d}D^{\un c}F^{\un e\ov a\ov c}-20D^{\un d}D^{\un e}F^{\un c\ov a\ov c}\}+2D_{\un d}F^{\un d\ov b}{}_{\ov c}G^{\ov c\ov a\un c}+12D_{\ov c}F_{\un d}{}^{\ov a}{}_{\ov d}\tilde G^{\ov b\ov d\un d\ov c\un c}\big)+F_{\ov c}{}^{\un b}{}_{\un c}\big(D^{\un c}F_{\un d}{}^{\ov c}{}_{\ov d}\{16G^{\ov d\ov b\un d\ov a\un a}+16G^{\un a\ov b\ov a\ov d\un d}-6G^{\un d\ov b\ov a\ov d\un a}-11G^{\un d\ov d\un a\ov b\ov a}\}+G^{\ov a\ov b}{}_{\ov d\un d}\{2D^{\un c}D^{\un a}F^{\un d\ov c\ov d}-4D^{\un c}D^{\un d}F^{\un a\ov c\ov d}-4D^{\un d}D^{\ov c}F^{\ov d\un a\un c}-4D^{\un d}D^{\ov d}F^{\ov c\un a\un c}\}+G^{\ov c}{}_{\un d}{}^{\un a}{}_{\un e}\{-4D^{\un c}D^{\un e}F^{\un d\ov a\ov b}+4D^{\un d}D^{\un e}F^{\un c\ov a\ov b}+4D^{\un e}D^{\un d}F^{\un c\ov a\ov b}\}+D_{\un d}F^{\ov c\un c}{}_{\un e}\{-12G^{\un a\ov a\un e\ov b\un d}+2G^{\un e\ov a\un a\ov b\un d}\}+D_{\un d}F^{\un a\ov a}{}_{\ov d}\{12G^{\un c\ov b\ov d\ov c\un d}+16G^{\un c\ov c\un d\ov b\ov d}\}+D_{\un d}F^{\un a\ov b}{}_{\ov d}\{-6G^{\un d\ov d\ov a\ov c\un c}-6G^{\un d\ov c\un c\ov d\ov a}\}+D_{\un d}F^{\un a\ov c}{}_{\ov d}\{6G^{\un c\ov b\ov a\ov d\un d}+6G^{\un c\ov d\un d\ov b\ov a}\}+D_{\un d}D^{\un c}F_{\un e}{}^{\ov a\ov b}\{\tilde G^{\ov c\un a\un d\un e}+\tilde G^{\ov c\un e\un a\un d}\}+D_{\ov d}D^{\ov c}F_{\un d}{}^{\ov a\ov b}\{8G^{\ov d\un c\un a\un d}+11\tilde G^{\ov d\un a\un c\un d}\}+G^{\ov b}{}_{\ov d}{}^{\ov c}{}_{\un d}\{2D^{\un c}D^{\un d}F^{\un a\ov a\ov d}+2D^{\un d}D^{\un c}F^{\un a\ov a\ov d}\}+G^{\ov b\un a}{}_{\ov d\un d}\{-12D^{\un c}D^{\ov c}F^{\un d\ov a\ov d}+20D^{\un d}D^{\ov c}F^{\un c\ov a\ov d}\}+G^{\ov c}{}_{\un d}{}^{\un c}{}_{\un e}\{-8D^{\un d}D^{\un a}F^{\un e\ov a\ov b}+2D^{\un d}D^{\un e}F^{\un a\ov a\ov b}\}+10F_{\un d}{}^{\ov a}{}_{\ov d}D^{\un c}F^{\un a\ov c}{}_{\ov e}D^{\ov e}F^{\un d\ov b\ov d}-24D^{\un a}F_{\un d}{}^{\ov a}{}_{\ov d}G^{\un c\ov c\un d\ov b\ov d}+6D^{\un a}F_{\un d}{}^{\ov b}{}_{\ov d}G^{\un d\ov c\un c\ov d\ov a}-16D^{\un c}F_{\un d}{}^{\ov b}{}_{\ov d}G^{\un d\ov c\un a\ov d\ov a}+4D_{\ov d}F^{\ov c\un a}{}_{\un d}G^{\un c\ov d\un d\ov b\ov a}+17D_{\ov d}F^{\un a\ov a}{}_{\ov e}G^{\ov d\ov b\ov e\ov c\un c}+34D_{\ov d}F^{\un a\ov b}{}_{\ov e}G^{\ov d\ov e\ov a\ov c\un c}-\tfrac{3}{2}D^{\ov c}D_{\ov d}F^{\un a\ov a}{}_{\ov e}G^{\ov b\ov e\ov d\un c}+3D^{\ov c}D_{\ov d}F^{\un a\ov b}{}_{\ov e}G^{\ov a\ov e\ov d\un c}+2D^{\un a}D^{\ov c}F_{\un d}{}^{\ov a\ov b}G^{\un c\un d}-4D_{\un d}D^{\ov c}F^{\un a\un c}{}_{\un e}G^{\ov a\un e\ov b\un d}+2D_{\un d}D^{\ov c}F^{\un c\ov a\ov b}G^{\un a\un d}\big)+F_{\un c}{}^{\ov a}{}_{\ov c}\big(G^{\ov c\un c}{}_{\ov d\un d}\{7D^{\un b}D^{\un a}F^{\un d\ov b\ov d}-12D^{\un b}D^{\un d}F^{\un a\ov b\ov d}+8D^{\un d}D^{\un a}F^{\un b\ov b\ov d}-16D^{\un d}D^{\un b}F^{\un a\ov b\ov d}\}+D^{\ov c}F^{\un c}{}_{\ov d\ov e}\{16G^{\ov b\ov d\un a\ov e\un b}+8\tilde G^{\ov e\ov d\un b\ov b\un a}\}+D_{\un d}F^{\un a\un b}{}_{\un e}\{6G^{\un c\ov b\un d\ov c\un e}-6G^{\un c\ov c\un d\ov b\un e}\}+D_{\un d}F^{\un c\ov c}{}_{\ov d}\{8G^{\un a\ov b\un b\ov d\un d}+18G^{\un a\ov d\un b\ov b\un d}\}+D^{\un b}D^{\un a}F_{\un d}{}^{\ov c}{}_{\ov d}\{-2G^{\ov b\un c\ov d\un d}+4G^{\ov b\un d\ov d\un c}\}+D_{\un d}D_{\ov d}F^{\un c\ov b\ov c}\{10G^{\ov d\un a\un b\un d}-\tfrac{15}{2}\tilde G^{\ov d\un a\un b\un d}\}+D_{\ov d}D^{\un b}F_{\un d}{}^{\ov b\ov c}\{14\tilde G^{\ov d\un a\un c\un d}-6\tilde G^{\ov d\un d\un a\un c}\}+D_{\ov d}D_{\un d}F^{\un b\ov b\ov c}\{-\tfrac{11}{2}\tilde G^{\ov d\un a\un c\un d}+3\tilde G^{\ov d\un d\un a\un c}\}+G^{\ov b}{}_{\un d}{}^{\ov c}{}_{\un e}\{-4D^{\un c}D^{\un a}F^{\un b\un d\un e}-4D^{\un d}D^{\un a}F^{\un b\un c\un e}\}+G_{\ov d}{}^{\un b\un a}{}_{\un d}\{8D^{\ov d}D^{\un c}F^{\un d\ov b\ov c}-4D^{\ov d}D^{\un d}F^{\un c\ov b\ov c}\}+G_{\un d\ov d}{}^{\ov c\un a\un b}\{-22D^{\un c}F^{\un d\ov b\ov d}+4D^{\un d}F^{\un c\ov b\ov d}\}+F^{\un a}{}_{\ov d\ov e}D^{\un b}F^{\un c\ov b\ov c}D_{\un d}F^{\un d\ov d\ov e}-8D^{\ov b}F^{\un a}{}_{\ov d\ov e}\tilde G^{\ov e\ov d\un b\ov c\un c}+9D^{\un b}F_{\un d}{}^{\ov b}{}_{\ov d}G^{\un a\ov c\un c\ov d\un d}-8D^{\un c}F^{\un b}{}_{\un d\un e}G^{\un a\ov c\un e\ov b\un d}-8D_{\un d}F^{\un a\un c}{}_{\un e}G^{\un e\ov c\un b\ov b\un d}+4D_{\ov d}F^{\un a\un c}{}_{\un d}\tilde G^{\ov b\ov c\un b\ov d\un d}-6D_{\ov d}F^{\un c\ov c}{}_{\ov e}\tilde G^{\ov b\ov e\un b\ov d\un a}-4D^{\un b}D_{\un d}F^{\un a\ov c}{}_{\ov d}G^{\ov b\un c\ov d\un d}+2D^{\un c}D^{\un a}F_{\ov d}{}^{\un b}{}_{\un d}G^{\ov b\ov c\ov d\un d}+20D^{\un c}D_{\ov d}F_{\un d}{}^{\ov b\ov c}\tilde G^{\ov d\un a\un b\un d}\big)+F_{\un c\un d\un e}\big(D^{\un d}F^{\un e\ov a}{}_{\ov c}\{-G^{\un a\ov b\ov c\un c\un b}-G^{\un b\ov b\ov c\un c\un a}+G^{\un c\ov b\ov c\un a\un b}+\tfrac{1}{2}G^{\un c\ov c\un a\ov b\un b}\}+G_{\ov c}{}^{\un d\un a\un e}\{-8D^{\ov c}D^{\un b}F^{\un c\ov a\ov b}+4D^{\ov c}D^{\un c}F^{\un b\ov a\ov b}-16D^{\un b}D^{\ov c}F^{\un c\ov a\ov b}+8D^{\un c}D^{\ov c}F^{\un b\ov a\ov b}\}+D^{\un c}F^{\un a\ov a}{}_{\ov c}\{G^{\un d\ov c\ov b\un e\un b}+\tfrac{3}{2}G^{\un d\ov b\un e\ov c\un b}-\tfrac{5}{4}G^{\un d\ov c\un e\ov b\un b}\}+D_{\ov c}F^{\un a\un b\un c}\{4\tilde G^{\ov b\ov a\un e\ov c\un d}-\tfrac{1}{2}G^{\un d\ov c\un e\ov a\ov b}\}+D^{\un d}D_{\ov c}F^{\un e\ov a\ov b}\{-G^{\ov c\un c\un a\un b}+\tilde G^{\ov c\un a\un b\un c}\}+G^{\un b\un c}\{\tfrac{3}{8}D^{\un d}D^{\un a}F^{\un e\ov a\ov b}-\tfrac{3}{16}D^{\un d}D^{\un e}F^{\un a\ov a\ov b}\}-3D^{\un a}F^{\un b\ov a}{}_{\ov c}G^{\un c\ov c\un d\ov b\un e}+D^{\un a}F^{\un b\un c}{}_{\un f}G^{\un d\ov a\un e\ov b\un f}-\tfrac{3}{16}D^{\un c}F^{\un a\ov a\ov b}G^{\un d\un e\un b}+D^{\un c}F^{\un a\ov b}{}_{\ov c}G^{\un e\ov a\un b\ov c\un d}-\tfrac{17}{4}D^{\un c}F^{\un b\ov b}{}_{\ov c}G^{\un e\ov a\un a\ov c\un d}-\tfrac{1}{2}D^{\un c}F^{\un e\ov a\ov b}G^{\un a\un b\un d}+5D^{\un c}F^{\un e\ov b}{}_{\ov c}G^{\un a\ov a\un b\ov c\un d}+D^{\un d}F^{\un b\un e}{}_{\un f}G^{\un c\ov a\un a\ov b\un f}+\tfrac{3}{16}D^{\un d}F^{\un e\ov a\ov b}G^{\un c\un a\un b}-D^{\un d}F^{\un e\ov b}{}_{\ov c}G^{\un c\ov c\un a\ov a\un b}+\tfrac{9}{16}D^{\un e}F^{\un a\ov a\ov b}G^{\un c\un b\un d}+4D_{\un f}F^{\un a\un b\un f}G^{\un c\ov a\un d\ov b\un e}\big)+D_{\un c}F_{\un d\ov c\ov d}\big(F^{\ov b\un c\un d}\{\tfrac{1}{2}G^{\un b\ov d\ov c\ov a\un a}+\tfrac{1}{2}G^{\un b\ov a\un a\ov d\ov c}\}+D^{\ov b}F^{\un b\ov c\ov d}\{-4G^{\ov a\un c\un a\un d}-\tfrac{1}{2}\tilde G^{\ov a\un d\un a\un c}\}+D^{\un a}F^{\un d\ov a\ov d}\{-24G^{\ov b\un b\ov c\un c}+28G^{\ov b\un c\ov c\un b}\}+D^{\un b}F^{\un d\ov c\ov d}\{-2G^{\ov a\un a\ov b\un c}+2G^{\ov a\un c\ov b\un a}\}+D^{\un c}F^{\un b\ov c\ov d}\{-\tfrac{3}{2}G^{\ov a\un a\ov b\un d}+\tfrac{3}{2}G^{\ov a\un d\ov b\un a}\}+D^{\un d}F^{\un b\ov c\ov d}\{\tfrac{7}{2}G^{\ov a\un a\ov b\un c}-\tfrac{7}{2}G^{\ov a\un c\ov b\un a}\}-2F^{\ov a\un a\un c}G^{\ov b\ov c\un b\ov d\un d}+4F^{\ov b\un a\un c}G^{\ov a\ov c\un b\ov d\un d}+D^{\ov a}F^{\un b\ov c\ov d}\tilde G^{\ov b\un d\un a\un c}-8D^{\ov b}F^{\un c\ov c\ov d}G^{\ov a\un b\un a\un d}+2D^{\ov c}F^{\un a\un b\un c}G^{\ov a\ov b\ov d\un d}-D^{\ov c}F^{\un b\ov a\ov b}\tilde G^{\ov d\un a\un c\un d}+2D^{\ov c}F^{\un c\ov a\ov b}\tilde G^{\ov d\un d\un a\un b}-12D^{\ov c}F^{\un d\ov a\ov b}G^{\ov d\un c\un a\un b}+16D^{\ov d}F^{\un c\ov a\ov b}\tilde G^{\ov c\un a\un b\un d}-8D^{\ov d}F^{\un d\ov a\ov b}\tilde G^{\ov c\un a\un b\un c}-6D^{\un a}F^{\un b\ov a\ov d}G^{\ov b\un d\ov c\un c}-2D^{\un a}F^{\un b\ov b\ov c}G^{\ov a\un d\ov d\un c}-12D^{\un c}F^{\un a\ov a\ov d}G^{\ov b\un b\ov c\un d}+\tfrac{93}{2}D^{\un d}F^{\un a\ov a\ov d}G^{\ov b\un b\ov c\un c}\big)+F^{\un a\ov a}{}_{\ov c}\big(D_{\un c}F_{\un d}{}^{\ov b}{}_{\ov d}\{-18G^{\un b\ov d\un c\ov c\un d}+8G^{\un b\ov d\un d\ov c\un c}-G^{\un c\ov d\un d\ov c\un b}+G^{\un d\ov d\un c\ov c\un b}\}+D_{\ov d}F_{\un c}{}^{\ov b}{}_{\ov e}\{-14G^{\ov d\ov e\un b\ov c\un c}+7G^{\ov d\ov e\un c\ov c\un b}+24\tilde G^{\ov e\ov c\un c\ov d\un b}-12G^{\un c\ov d\un b\ov e\ov c}\}+G^{\ov b}{}_{\ov d\ov e\un c}\{-3D^{\ov e}D^{\un b}F^{\un c\ov c\ov d}+\tfrac{3}{2}D^{\ov e}D^{\un c}F^{\un b\ov c\ov d}+12D^{\un c}D^{\ov e}F^{\un b\ov c\ov d}\}+D_{\un c}F^{\un b}{}_{\un d\un e}\{G^{\un c\ov b\un d\ov c\un e}-G^{\un d\ov b\un c\ov c\un e}\}+D_{\ov d}F_{\ov e}{}^{\un b}{}_{\un c}\{8G^{\ov d\ov b\ov c\ov e\un c}+10G^{\ov e\ov b\ov c\ov d\un c}\}+D_{\un c}D_{\ov d}F_{\un d}{}^{\ov b\ov c}\{-12G^{\ov d\un c\un b\un d}+8G^{\ov d\un d\un b\un c}\}+G_{\ov d}{}^{\ov c}{}_{\un c}\{-2D^{\un b}F^{\un c\ov b\ov d}+\tfrac{3}{2}D^{\un c}F^{\un b\ov b\ov d}\}+2D^{\ov b}F_{\un c\ov d\ov e}G^{\un b\ov c\un c\ov e\ov d}-D_{\un c}F^{\un b\un c}{}_{\un d}G^{\ov b\ov c\un d}+D_{\un c}F^{\un c\ov b}{}_{\ov d}G^{\ov d\ov c\un b}-D_{\ov d}F^{\un b}{}_{\un c\un d}G^{\ov d\ov b\un c\ov c\un d}-2D^{\un b}D^{\ov c}F_{\un c\ov d\ov e}G^{\ov d\ov e\ov b\un c}+16D^{\un b}D_{\ov d}F_{\un c}{}^{\ov b}{}_{\ov e}G^{\ov c\ov e\ov d\un c}\big)+F^{\un b}{}_{\un c\un d}\big(D^{\ov b}F^{\un d}{}_{\ov c\ov d}\{4G^{\un c\ov d\ov c\ov a\un a}-8G^{\un a\ov a\un c\ov d\ov c}+4G^{\un c\ov a\un a\ov d\ov c}\}+D_{\ov c}F^{\un a\ov a}{}_{\ov d}\{-40G^{\ov c\ov b\un c\ov d\un d}+24\tilde G^{\ov b\ov d\un d\ov c\un c}\}+D_{\un e}D_{\ov c}F^{\un d\ov a\ov b}\{4G^{\ov c\un c\un a\un e}+2\tilde G^{\ov c\un a\un c\un e}\}+G^{\un c}{}_{\ov c}{}^{\un d\ov b}{}_{\un e}\{-3D^{\un a}F^{\un e\ov a\ov c}+D^{\un e}F^{\un a\ov a\ov c}\}+G^{\un d}{}_{\un e}\{D^{\un a}D^{\un c}F^{\un e\ov a\ov b}-2D^{\un a}D^{\un e}F^{\un c\ov a\ov b}\}+\tfrac{5}{4}F^{\un a}{}_{\ov c\ov d}D^{\un c}F^{\un d\ov a\ov b}D_{\un e}F^{\un e\ov c\ov d}+4D^{\ov a}F^{\un d}{}_{\ov c\ov d}\tilde G^{\ov d\ov c\un c\ov b\un a}+24D^{\ov b}F^{\un a}{}_{\ov c\ov d}G^{\ov a\ov d\un d\ov c\un c}+\tfrac{7}{8}D^{\un a}F_{\un e}{}^{\ov a\ov b}G^{\un c\un d\un e}-2D^{\un c}F^{\un a\ov a}{}_{\ov c}G^{\ov b\ov c\un d}-2D^{\un c}F^{\un a\un d}{}_{\un e}G^{\ov b\ov a\un e}+2D_{\un e}F_{\ov c}{}^{\un a\un e}G^{\un c\ov c\un d\ov a\ov b}+24D_{\ov c}F^{\un a\ov b}{}_{\ov d}\tilde G^{\ov d\ov a\un d\ov c\un c}-14D_{\ov c}F^{\un a\un d}{}_{\un e}G^{\ov c\ov b\un c\ov a\un e}+4D_{\un e}D^{\un a}F^{\un d\ov a}{}_{\ov c}G^{\ov b\un e\ov c\un c}\big)+G^{\ov a}{}_{\ov c\ov d\un c}\big(D_{\ov e}F^{\un a\ov b\ov c}\{-17D^{\ov d}F^{\ov e\un b\un c}-14D^{\ov e}F^{\ov d\un b\un c}-12D^{\un b}F^{\un c\ov d\ov e}\}+D^{\ov d}F^{\un a\ov b}{}_{\ov e}\{-3D^{\un b}F^{\un c\ov c\ov e}+27D^{\un c}F^{\un b\ov c\ov e}\}+D^{\ov d}F^{\un a\un b}{}_{\un d}\{-11D^{\un c}F^{\un d\ov b\ov c}+3D^{\un d}F^{\un c\ov b\ov c}\}+D^{\ov d}F^{\un b\ov b}{}_{\ov e}\{5D^{\un a}F^{\un c\ov c\ov e}-\tfrac{27}{2}D^{\un c}F^{\un a\ov c\ov e}\}+D^{\ov d}F^{\un c\ov c}{}_{\ov e}\{-4D^{\un a}F^{\un b\ov b\ov e}+15D^{\un b}F^{\un a\ov b\ov e}\}+D_{\ov e}F^{\un b\ov b\ov c}\{\tfrac{17}{2}D^{\ov d}F^{\ov e\un a\un c}+7D^{\ov e}F^{\ov d\un a\un c}\}+8F^{\un b\ov b}{}_{\ov e}D^{\un a}D^{\ov d}F^{\un c\ov c\ov e}-7D^{\ov d}F^{\un b\ov c}{}_{\ov e}D^{\un a}F^{\un c\ov b\ov e}-7D^{\ov d}F^{\un b\un c}{}_{\un d}D^{\un a}F^{\un d\ov b\ov c}-7D^{\ov d}F_{\un d}{}^{\ov b\ov c}D^{\un a}F^{\un b\un c\un d}-4D^{\un c}F^{\un a\ov b\ov c}D_{\un d}F^{\ov d\un b\un d}+2D^{\un c}F^{\un b\ov b\ov c}D_{\un d}F^{\ov d\un a\un d}\big)+F^{\un b}{}_{\ov c\ov d}\big(D_{\un c}F_{\un d}{}^{\ov a\ov b}\{\tfrac{1}{2}G^{\un a\ov d\ov c\un c\un d}-\tfrac{3}{2}G^{\un d\ov d\ov c\un a\un c}-\tfrac{1}{2}G^{\un c\ov d\un a\ov c\un d}+3G^{\un d\ov d\un a\ov c\un c}\}+G^{\ov c\ov d}{}_{\ov e\un c}\{-\tfrac{13}{8}D^{\ov e}D^{\un a}F^{\un c\ov a\ov b}+\tfrac{13}{16}D^{\ov e}D^{\un c}F^{\un a\ov a\ov b}-2D^{\un a}D^{\ov e}F^{\un c\ov a\ov b}\}+D_{\ov e}F_{\un c}{}^{\ov a\ov b}\{-\tfrac{7}{2}G^{\un a\ov d\ov c\ov e\un c}+4G^{\un c\ov e\un a\ov d\ov c}\}+G^{\ov a\ov b}{}_{\ov e\un c}\{\tfrac{3}{2}D^{\ov e}D^{\un a}F^{\un c\ov c\ov d}-2D^{\un c}D^{\ov e}F^{\un a\ov c\ov d}\}+G^{\ov b\ov c}{}_{\ov e\un c}\{-17D^{\ov e}D^{\un a}F^{\un c\ov a\ov d}+\tfrac{17}{2}D^{\ov e}D^{\un c}F^{\un a\ov a\ov d}\}+G^{\ov a}{}_{\un c}{}^{\ov b}{}_{\un d}\{-2D^{\un d}D^{\un a}F^{\un c\ov c\ov d}+\tfrac{3}{4}D^{\un d}D^{\un c}F^{\un a\ov c\ov d}\}-14D_{\ov e}F^{\ov c\un a}{}_{\un c}G^{\ov d\ov b\ov a\ov e\un c}+2D_{\un c}D^{\ov c}F_{\un d}{}^{\ov a\ov b}\tilde G^{\ov d\un a\un c\un d}\big)+G_{\un c\un d}\big(F^{\ov b\un d}{}_{\un e}\{-2D^{\un e}D^{\un a}F^{\ov a\un b\un c}+D^{\un e}D^{\un b}F^{\ov a\un a\un c}\}+D^{\un b}F^{\un a\un c}{}_{\un e}\{2D^{\un d}F^{\un e\ov a\ov b}-\tfrac{1}{2}D^{\un e}F^{\un d\ov a\ov b}\}+D^{\un b}F^{\un c\ov a}{}_{\ov c}\{\tfrac{7}{8}D^{\un a}F^{\un d\ov b\ov c}-\tfrac{7}{2}D^{\un d}F^{\un a\ov b\ov c}\}+D^{\un c}F^{\un b\ov b}{}_{\ov c}\{\tfrac{23}{4}D^{\un a}F^{\un d\ov a\ov c}-3D^{\un d}F^{\un a\ov a\ov c}\}+D_{\un e}F^{\un a\un b\un c}\{\tfrac{5}{4}D^{\un d}F^{\un e\ov a\ov b}+\tfrac{1}{8}D^{\un e}F^{\un d\ov a\ov b}\}-D^{\ov a}F_{\ov c}{}^{\un a\un c}D^{\ov b}F^{\ov c\un b\un d}+2D^{\ov a}F_{\ov c}{}^{\un b\un d}D^{\ov b}F^{\ov c\un a\un c}-\tfrac{1}{2}D^{\un a}F^{\un c\ov a\ov b}D_{\un e}F^{\un b\un d\un e}-\tfrac{23}{8}D^{\un a}F^{\un c\ov a}{}_{\ov c}D^{\un b}F^{\un d\ov b\ov c}+4D^{\un c}F^{\un a\ov b}{}_{\ov c}D^{\un d}F^{\un b\ov a\ov c}-\tfrac{3}{2}D_{\ov c}F^{\ov a\un a\un d}D^{\ov c}F^{\ov b\un b\un c}+3D_{\ov c}F^{\ov a\un b\un c}D^{\ov c}F^{\ov b\un a\un d}\big)+D_{\ov c}F_{\un c\ov d\ov e}\big(D^{\ov c}F^{\un b\ov d\ov e}\{\tfrac{3}{2}G^{\ov a\un a\ov b\un c}-\tfrac{3}{2}G^{\ov a\un c\ov b\un a}\}+G^{\ov a\ov b\ov c\un b}\{-2D^{\un a}F^{\un c\ov d\ov e}+2D^{\un c}F^{\un a\ov d\ov e}\}+3D^{\ov a}F^{\un a\ov d\ov e}G^{\ov b\un b\ov c\un c}-4D^{\ov a}F^{\un c\ov d\ov e}G^{\ov b\un a\ov c\un b}+4D^{\ov b}F^{\un a\ov d\ov e}G^{\ov a\un c\ov c\un b}+2D^{\ov b}F^{\un c\ov d\ov e}G^{\ov a\un a\ov c\un b}-6D^{\ov c}F^{\ov d\un a\un c}G^{\ov a\ov b\ov e\un b}+12D^{\ov c}F^{\un a\ov a\ov e}G^{\ov b\un b\ov d\un c}-4D^{\un a}F^{\un b\ov a\ov c}G^{\ov d\ov e\ov b\un c}-2D^{\un a}F^{\un b\ov d\ov e}G^{\ov a\ov b\ov c\un c}-6D^{\un a}F^{\un c\ov a\ov c}G^{\ov d\ov e\ov b\un b}-7D^{\un a}F^{\un c\ov b\ov d}G^{\ov a\ov e\ov c\un b}-\tfrac{3}{2}D^{\un c}F^{\un a\ov a\ov e}G^{\ov b\ov d\ov c\un b}\big)+G_{\ov c\ov d\ov e\un c}\big(F^{\un a\ov b\ov c}\{-3D^{\ov e}D^{\un b}F^{\un c\ov a\ov d}+3D^{\ov e}D^{\un c}F^{\un b\ov a\ov d}\}+F^{\un b\ov b\ov c}\{10D^{\ov e}D^{\un a}F^{\un c\ov a\ov d}-\tfrac{23}{4}D^{\ov e}D^{\un c}F^{\un a\ov a\ov d}\}+D^{\ov e}F^{\un a\ov a\ov d}\{2D^{\un b}F^{\un c\ov b\ov c}+\tfrac{67}{4}D^{\un c}F^{\un b\ov b\ov c}\}+D^{\ov e}F^{\un c\ov b\ov c}\{15D^{\un a}F^{\un b\ov a\ov d}-4D^{\un b}F^{\un a\ov a\ov d}\}-2F^{\ov a\un a\un c}D^{\ov b}D^{\ov e}F^{\un b\ov c\ov d}+4F^{\ov b\un a\un c}D^{\ov a}D^{\ov e}F^{\un b\ov c\ov d}+6D^{\ov a}F^{\un a\ov c\ov d}D^{\un c}F^{\un b\ov b\ov e}+2D^{\ov a}F^{\un c\ov c\ov d}D^{\un a}F^{\un b\ov b\ov e}-2D^{\ov e}F^{\un b\ov a\ov b}D^{\un a}F^{\un c\ov c\ov d}+\tfrac{39}{16}D^{\ov e}F^{\un b\ov c\ov d}D^{\un c}F^{\un a\ov a\ov b}\big)+D_{\ov c}F_{\un c}{}^{\ov a}{}_{\ov d}\big(D_{\un d}F^{\un c\ov b\ov d}\{30G^{\ov c\un a\un b\un d}+12G^{\ov c\un d\un a\un b}-13\tilde G^{\ov c\un a\un b\un d}+7\tilde G^{\ov c\un d\un a\un b}\}+D_{\un d}F^{\un b\ov b\ov d}\{12G^{\ov c\un d\un a\un c}-\tfrac{27}{2}\tilde G^{\ov c\un a\un c\un d}-\tfrac{3}{2}\tilde G^{\ov c\un c\un a\un d}\}+D^{\un b}F_{\un d}{}^{\ov b\ov d}\{34\tilde G^{\ov c\un a\un c\un d}+3\tilde G^{\ov c\un c\un a\un d}\}+D^{\un c}F_{\un d}{}^{\ov b\ov d}\{30\tilde G^{\ov c\un a\un b\un d}+10\tilde G^{\ov c\un d\un a\un b}\}-11F^{\un b\ov b}{}_{\ov e}G^{\un a\ov e\ov d\ov c\un c}+7D^{\un a}F_{\un d}{}^{\ov b\ov d}\tilde G^{\ov c\un c\un b\un d}\big)+G_{\ov c\un c}{}^{\un b}{}_{\un d}\big(F^{\un a\ov b}{}_{\ov d}\{12D^{\un c}D^{\ov c}F^{\un d\ov a\ov d}-8D^{\un d}D^{\ov c}F^{\un c\ov a\ov d}\}+D^{\un a}F_{\un e}{}^{\ov a\ov b}\{12D^{\un c}F^{\ov c\un d\un e}-8D^{\un d}F^{\ov c\un c\un e}\}+D_{\un e}F^{\ov c\un a\un e}\{-2D^{\un c}F^{\un d\ov a\ov b}+2D^{\un d}F^{\un c\ov a\ov b}\}+D_{\un e}F^{\un a\ov a\ov b}\{-2D^{\un c}F^{\ov c\un d\un e}+2D^{\un d}F^{\ov c\un c\un e}\}+D_{\ov d}F^{\un d\ov a\ov b}\{-8D^{\ov c}F^{\ov d\un a\un c}-12D^{\ov d}F^{\ov c\un a\un c}\}-24D^{\ov c}F^{\un d\ov b}{}_{\ov d}D^{\un a}F^{\un c\ov a\ov d}-4D^{\un a}F^{\ov c\un c}{}_{\un e}D^{\un d}F^{\un e\ov a\ov b}+12D_{\ov d}F^{\ov c\un a\un d}D^{\ov d}F^{\un c\ov a\ov b}\big)+G_{\un c\ov c\un d}{}^{\ov b\un b}\big(2G^{\un a\ov a\ov c\un c\un d}+6G^{\un c\ov c\ov a\un d\un a}-6G^{\un d\ov a\ov c\un a\un c}-\tfrac{19}{2}G^{\un a\ov a\un c\ov c\un d}+28G^{\un a\ov a\un d\ov c\un c}-10G^{\un a\ov c\un c\ov a\un d}+12G^{\un a\ov c\un d\ov a\un c}+7G^{\un c\ov a\un a\ov c\un d}+6G^{\un c\ov c\un a\ov a\un d}-2G^{\un c\ov c\un d\ov a\un a}-\tfrac{45}{2}G^{\un d\ov a\un a\ov c\un c}-16G^{\un d\ov c\un a\ov a\un c}+2G^{\un d\ov c\un c\ov a\un a}\big)+D^{\un a}F_{\un c}{}^{\ov a}{}_{\ov c}\big(D^{\un b}F_{\un d}{}^{\ov c}{}_{\ov d}\{20G^{\ov b\un c\ov d\un d}-8G^{\ov b\un d\ov d\un c}\}+D_{\ov d}F_{\un d}{}^{\ov b\ov c}\{24G^{\ov d\un b\un c\un d}+34\tilde G^{\ov d\un c\un b\un d}\}+G^{\ov c\un c}{}_{\ov d\un d}\{-\tfrac{47}{2}D^{\un b}F^{\un d\ov b\ov d}+24D^{\un d}F^{\un b\ov b\ov d}\}+G^{\un b}{}_{\un d}\{\tfrac{45}{8}D^{\un c}F^{\un d\ov b\ov c}-6D^{\un d}F^{\un c\ov b\ov c}\}+2F^{\un b\ov b}{}_{\ov d}G^{\ov d\ov c\un c}-16D_{\un d}F^{\un b\ov c}{}_{\ov d}G^{\ov b\un c\ov d\un d}+3D_{\ov d}F^{\un b\un c}{}_{\un d}G^{\ov b\ov c\ov d\un d}\big)+\tilde G_{\ov c}{}^{\un a}{}_{\un c\un d}\big(D^{\un c}F^{\ov c\un d}{}_{\un e}\{-2D^{\un b}F^{\un e\ov a\ov b}+\tfrac{1}{2}D^{\un e}F^{\un b\ov a\ov b}\}+D^{\un c}F_{\un e}{}^{\ov a\ov b}\{-D^{\ov c}F^{\un b\un d\un e}-D^{\un b}F^{\ov c\un d\un e}\}+2F^{\un b\ov a}{}_{\ov d}D^{\un c}D^{\ov c}F^{\un d\ov b\ov d}-2F^{\un b\ov b}{}_{\ov d}D^{\un c}D^{\ov c}F^{\un d\ov a\ov d}+3D^{\ov c}F^{\un b\ov a}{}_{\ov d}D^{\un c}F^{\un d\ov b\ov d}-\tfrac{3}{2}D^{\ov c}F^{\un b\ov b}{}_{\ov d}D^{\un c}F^{\un d\ov a\ov d}+7D^{\ov c}F^{\un d\ov b}{}_{\ov d}D^{\un b}F^{\un c\ov a\ov d}-2D^{\ov c}F_{\un e}{}^{\ov a\ov b}D^{\un c}F^{\un b\un d\un e}+11D^{\ov c}F_{\ov d}{}^{\un b\un c}D^{\ov d}F^{\un d\ov a\ov b}\big)+G_{\un c}{}^{\ov b}{}_{\un d\ov c}{}^{\un b}\big(3G^{\un a\ov c\ov a\un c\un d}-8G^{\un c\ov c\ov a\un d\un a}+7G^{\un d\ov a\ov c\un a\un c}-6G^{\un a\ov a\un c\ov c\un d}-8G^{\un a\ov a\un d\ov c\un c}+6G^{\un a\ov c\un c\ov a\un d}-8G^{\un a\ov c\un d\ov a\un c}-2G^{\un c\ov a\un d\ov c\un a}-8G^{\un c\ov c\un a\ov a\un d}+2G^{\un d\ov a\un c\ov c\un a}+10G^{\un d\ov c\un a\ov a\un c}\big)+D^{\un b}F_{\un c\ov c\ov d}\big(2D^{\ov b}F_{\un d}{}^{\ov c\ov d}G^{\ov a\un a\un c\un d}-6D^{\ov c}F^{\un a\ov a}{}_{\ov e}G^{\ov b\ov e\ov d\un c}+2D^{\un a}F^{\ov a\un c}{}_{\un d}G^{\ov c\ov d\ov b\un d}+\tfrac{9}{8}D^{\un a}F_{\un d}{}^{\ov c\ov d}G^{\ov a\un d\ov b\un c}-D_{\un d}F^{\ov c\un a\un d}G^{\ov a\ov b\ov d\un c}+4D_{\un d}F^{\un a\ov a\ov b}G^{\ov c\un d\ov d\un c}+\tfrac{23}{2}D_{\un d}F^{\un a\ov a\ov d}G^{\ov b\un d\ov c\un c}+\tfrac{7}{8}D_{\un d}F^{\un a\ov c\ov d}G^{\ov a\un c\ov b\un d}+8D_{\ov e}F^{\un a\ov c\ov d}G^{\ov a\ov e\ov b\un c}\big)+G_{\un c\ov c}{}^{\un b\ov b}{}_{\un d}\big(-9G^{\un d\ov c\ov a\un a\un c}-6G^{\un a\ov a\un c\ov c\un d}-40G^{\un a\ov a\un d\ov c\un c}+6G^{\un a\ov c\un c\ov a\un d}-8G^{\un a\ov c\un d\ov a\un c}+8G^{\un c\ov a\un a\ov c\un d}-4G^{\un c\ov c\un a\ov a\un d}+22G^{\un d\ov a\un a\ov c\un c}+6G^{\un d\ov c\un a\ov a\un c}\big)+G_{\un c}{}^{\un b}{}_{\un d}\big(\tfrac{21}{8}G^{\un a\ov b\ov a\un c\un d}+\tfrac{11}{4}G^{\un d\ov a\ov b\un a\un c}+\tfrac{43}{8}G^{\un a\ov a\un c\ov b\un d}-4G^{\un a\ov a\un d\ov b\un c}-3G^{\un a\ov b\un c\ov a\un d}-\tfrac{1}{4}G^{\un c\ov a\un d\ov b\un a}+\tfrac{7}{4}G^{\un c\ov b\un a\ov a\un d}+\tfrac{11}{4}G^{\un d\ov a\un c\ov b\un a}-\tfrac{11}{4}G^{\un d\ov b\un c\ov a\un a}\big)+F^{\un b\ov b}{}_{\ov c}\big(D_{\un c}F^{\un a}{}_{\un d\un e}\{-4G^{\un c\ov c\un d\ov a\un e}+4G^{\un d\ov c\un c\ov a\un e}\}+D_{\un c}F_{\un d}{}^{\ov a}{}_{\ov d}\{G^{\un a\ov c\ov d\un c\un d}+4G^{\un d\ov d\ov c\un a\un c}\}+\tfrac{5}{2}D_{\un c}F^{\un a\ov a}{}_{\ov d}G^{\ov c\ov d\un c}+4D_{\un c}F^{\un a\un c}{}_{\un d}G^{\ov c\ov a\un d}+8D_{\ov d}F^{\un a}{}_{\un c\un d}G^{\ov d\ov c\un c\ov a\un d}+13D_{\un c}D_{\un d}F^{\un a\ov a}{}_{\ov d}G^{\ov c\un c\ov d\un d}\big)+G^{\ov a}{}_{\ov c}{}^{\un a}{}_{\ov d\un c}\big(8G^{\ov b\ov c\un b\ov d\un c}-20G^{\ov b\ov c\un c\ov d\un b}-8G^{\ov b\ov d\un b\ov c\un c}+10G^{\ov b\ov d\un c\ov c\un b}+12\tilde G^{\ov d\ov c\un c\ov b\un b}-8G^{\un b\ov c\ov d\ov b\un c}-16G^{\un c\ov d\ov c\ov b\un b}-12G^{\un c\ov b\un b\ov d\ov c}\big)+G_{\un c\ov c\un d}{}^{\ov a\un b}\big(5G^{\un d\ov b\ov c\un a\un c}+6G^{\un a\ov b\un c\ov c\un d}-10G^{\un c\ov b\un a\ov c\un d}-2G^{\un c\ov b\un d\ov c\un a}+2G^{\un c\ov c\un d\ov b\un a}+26G^{\un d\ov b\un a\ov c\un c}+2G^{\un d\ov b\un c\ov c\un a}-2G^{\un d\ov c\un c\ov b\un a}\big)+G_{\ov c\un c\ov d\un d}\big(F^{\ov b\un a\un d}\{-8D^{\un b}D^{\ov a}F^{\un c\ov c\ov d}+16D^{\un c}D^{\ov a}F^{\un b\ov c\ov d}\}+F^{\un b\ov a\ov d}\{4D^{\un c}D^{\un a}F^{\un d\ov b\ov c}-4D^{\un c}D^{\un d}F^{\un a\ov b\ov c}\}+12F^{\ov b\un b\un d}D^{\un a}D^{\ov a}F^{\un c\ov c\ov d}-6D^{\un a}F^{\un b\ov b\ov d}D^{\un c}F^{\un d\ov a\ov c}+6D^{\un a}F^{\un c\ov a\ov b}D^{\un d}F^{\un b\ov c\ov d}\big)+G^{\un b}{}_{\ov c\un c}{}^{\ov b}{}_{\ov d}\big(-22G^{\ov c\ov a\un a\ov d\un c}+20G^{\ov c\ov a\un c\ov d\un a}+20G^{\ov c\ov d\un a\ov a\un c}-16G^{\ov c\ov d\un c\ov a\un a}+14\tilde G^{\ov d\ov a\un a\ov c\un c}-16G^{\un a\ov d\ov a\ov c\un c}-6G^{\un a\ov c\un c\ov d\ov a}\big)+G^{\un b}{}_{\ov c\un c}{}^{\ov a}{}_{\un d}\big(4G^{\un d\ov b\ov c\un a\un c}+4G^{\un a\ov b\un d\ov c\un c}+2G^{\un a\ov c\un c\ov b\un d}-4G^{\un a\ov c\un d\ov b\un c}+14G^{\un c\ov c\un d\ov b\un a}+4G^{\un d\ov b\un c\ov c\un a}-20G^{\un d\ov c\un c\ov b\un a}\big)+G^{\un b}{}_{\ov c\un c}{}^{\ov b}{}_{\un d}\big(8G^{\un d\ov a\ov c\un c\un a}+8G^{\un a\ov a\un c\ov c\un d}+12G^{\un a\ov a\un d\ov c\un c}+2G^{\un a\ov c\un c\ov a\un d}-4G^{\un a\ov c\un d\ov a\un c}-16G^{\un c\ov a\un a\ov c\un d}-G^{\un d\ov a\un a\ov c\un c}\big)+G^{\un a}{}_{\un c\un d}\big(-4F^{\ov b\un d}{}_{\un e}D^{\un e}F^{\ov a\un b\un c}-\tfrac{5}{4}G^{\un c\ov b\ov a\un b\un d}+2G^{\un b\ov a\un c\ov b\un d}-\tfrac{3}{4}G^{\un c\ov a\un d\ov b\un b}+5G^{\un c\ov b\un b\ov a\un d}+\tfrac{15}{4}G^{\un d\ov a\un c\ov b\un b}+\tfrac{3}{2}G^{\un d\ov b\un b\ov a\un c}\big)+G^{\un b}{}_{\un c\un d}\big(-4G^{\un a\ov b\ov a\un c\un d}-\tfrac{15}{4}G^{\un d\ov a\ov b\un a\un c}-6G^{\un a\ov a\un c\ov b\un d}+\tfrac{9}{4}G^{\un a\ov a\un d\ov b\un c}+\tfrac{3}{4}G^{\un c\ov a\un d\ov b\un a}-\tfrac{15}{4}G^{\un d\ov a\un c\ov b\un a}-3G^{\un d\ov b\un a\ov a\un c}\big)+F^{\un a\ov b}{}_{\ov c}\big(D_{\un c}F^{\un b}{}_{\un d\un e}\{2G^{\un c\ov c\un d\ov a\un e}-2G^{\un d\ov c\un c\ov a\un e}\}+D_{\ov d}F_{\ov e}{}^{\un b}{}_{\un c}\{8G^{\ov d\ov c\ov a\ov e\un c}+10G^{\ov e\ov c\ov a\ov d\un c}\}-2D_{\un c}F^{\un b\un c}{}_{\un d}G^{\ov c\ov a\un d}-2D_{\ov d}F^{\un b}{}_{\un c\un d}G^{\ov d\ov c\un c\ov a\un d}\big)+F^{\un a}{}_{\ov c\ov d}\big(D_{\un c}F^{\un c\ov c\ov d}\{\tfrac{5}{4}G^{\ov a\ov b\un b}-\tfrac{5}{4}G^{\ov b\ov a\un b}\}+G^{\ov a\ov b}{}_{\ov e\un c}\{\tfrac{9}{16}D^{\ov e}D^{\un c}F^{\un b\ov c\ov d}-2D^{\un b}D^{\ov e}F^{\un c\ov c\ov d}\}+G^{\ov b\ov c}{}_{\ov e\un c}\{-3D^{\ov e}D^{\un b}F^{\un c\ov a\ov d}-4D^{\un b}D^{\ov e}F^{\un c\ov a\ov d}\}\big)+D^{\un a}F_{\un c\ov c\ov d}\big(D^{\ov b}F_{\un d}{}^{\ov c\ov d}\{-4G^{\ov a\un b\un c\un d}+8\tilde G^{\ov a\un c\un b\un d}\}+D_{\un d}F^{\un d\ov c\ov d}\{-\tfrac{1}{2}G^{\ov a\un b\ov b\un c}+\tfrac{1}{2}G^{\ov a\un c\ov b\un b}\}+2D^{\un b}F^{\ov a\un c}{}_{\un d}G^{\ov c\ov d\ov b\un d}-2D_{\un d}F^{\un b\ov c\ov d}G^{\ov a\un c\ov b\un d}\big)+D_{\ov c}F_{\un c}{}^{\ov b}{}_{\ov d}\big(D_{\un d}F^{\un a\ov a\ov d}\{4G^{\ov c\un b\un c\un d}-7\tilde G^{\ov c\un d\un b\un c}\}+D_{\un d}F^{\un c\ov a\ov d}\{-10G^{\ov c\un a\un b\un d}+14\tilde G^{\ov c\un a\un b\un d}\}-15F^{\un b\ov a}{}_{\ov e}G^{\un a\ov d\ov e\ov c\un c}-27D^{\un c}F_{\un d}{}^{\ov a\ov d}\tilde G^{\ov c\un a\un b\un d}\big)+D_{\ov c}F_{\ov d}{}^{\un a}{}_{\un c}\big(D^{\ov c}F^{\ov d\un c}{}_{\un d}\{-4G^{\ov a\un b\ov b\un d}+4G^{\ov a\un d\ov b\un b}\}+12D^{\ov c}F^{\un b\ov d}{}_{\ov e}G^{\ov a\ov b\ov e\un c}-12D^{\ov c}F_{\un d}{}^{\ov a\ov b}\tilde G^{\ov d\un b\un c\un d}+4D^{\un b}F^{\ov c\un c}{}_{\un d}G^{\ov a\ov b\ov d\un d}-8D_{\ov e}F^{\un c\ov a\ov b}G^{\ov c\ov e\ov d\un b}\big)+G_{\ov c}{}^{\ov b}{}_{\un c}\big(-2G^{\un b\ov c\ov a\un a\un c}+2G^{\un c\ov c\ov a\un a\un b}+2G^{\un b\ov c\un a\ov a\un c}-2G^{\un b\ov c\un c\ov a\un a}-2G^{\un c\ov c\un a\ov a\un b}+G^{\un c\ov c\un b\ov a\un a}\big)+G^{\ov a}{}_{\ov c\un c\ov d}{}^{\un a}\big(8G^{\ov b\ov c\un c\ov d\un b}+16\tilde G^{\ov c\ov d\un c\ov b\un b}-16G^{\un b\ov d\ov c\ov b\un c}+8G^{\un c\ov d\ov c\ov b\un b}-16G^{\un b\ov b\un c\ov d\ov c}+8G^{\un c\ov b\un b\ov d\ov c}\big)+G_{\ov c}{}^{\ov b\un a}{}_{\ov d\un c}\big(20G^{\ov c\ov a\un c\ov d\un b}+40G^{\ov c\ov d\un b\ov a\un c}-34G^{\ov c\ov d\un c\ov a\un b}+24\tilde G^{\ov d\ov a\un b\ov c\un c}+7G^{\un c\ov d\ov a\ov c\un b}+20G^{\un c\ov c\un b\ov d\ov a}\big)+G_{\un c}{}^{\ov a\un b}{}_{\ov c\un d}\big(-9G^{\un a\ov b\ov c\un d\un c}+8G^{\un c\ov c\ov b\un a\un d}-G^{\un d\ov b\ov c\un a\un c}+6G^{\un a\ov b\un d\ov c\un c}-4G^{\un d\ov b\un a\ov c\un c}-8G^{\un d\ov c\un a\ov b\un c}\big)+G_{\un c}{}^{\ov b\un b}{}_{\ov c\un d}\big(-20G^{\un d\ov c\ov a\un a\un c}+\tfrac{35}{2}G^{\un a\ov a\un c\ov c\un d}-26G^{\un a\ov a\un d\ov c\un c}-5G^{\un c\ov a\un a\ov c\un d}+8G^{\un c\ov a\un d\ov c\un a}+\tfrac{7}{2}G^{\un d\ov a\un a\ov c\un c}\big)+G_{\un c\un d}{}^{\un a}\big(-\tfrac{3}{4}G^{\un c\ov a\un d\ov b\un b}+G^{\un c\ov b\un b\ov a\un d}+\tfrac{3}{4}G^{\un c\ov b\un d\ov a\un b}+\tfrac{3}{4}G^{\un d\ov a\un c\ov b\un b}-3G^{\un d\ov b\un b\ov a\un c}-\tfrac{3}{4}G^{\un d\ov b\un c\ov a\un b}\big)+G_{\un c\un d}{}^{\un b}\big(-\tfrac{3}{8}G^{\un a\ov b\ov a\un c\un d}+\tfrac{7}{4}G^{\un c\ov b\ov a\un d\un a}-\tfrac{5}{4}G^{\un d\ov a\ov b\un a\un c}-\tfrac{19}{8}G^{\un a\ov a\un c\ov b\un d}+4G^{\un a\ov a\un d\ov b\un c}-2G^{\un d\ov b\un a\ov a\un c}\big)+D^{\ov a}F_{\un c\ov c\ov d}\big(-12F^{\ov b\un b}{}_{\un d}G^{\un c\ov d\un a\ov c\un d}-2D^{\ov b}F^{\un a\ov c\ov d}G^{\un b\un c}+\tfrac{1}{2}D^{\ov b}F^{\un c\ov c\ov d}G^{\un a\un b}-4D_{\ov e}F^{\un a\ov c\ov d}G^{\ov b\un b\ov e\un c}+8D_{\ov e}F^{\un b\ov c\ov d}G^{\ov b\un a\ov e\un c}\big)+D_{\un c}F_{\ov c}{}^{\un a\un c}\big(D_{\un d}F^{\ov c}{}_{\un e}{}^{\un d}\{2G^{\ov a\un b\ov b\un e}-2G^{\ov a\un e\ov b\un b}\}+D_{\un d}F_{\un e}{}^{\ov a\ov b}\{-2\tilde G^{\ov c\un b\un d\un e}-2\tilde G^{\ov c\un e\un b\un d}\}-2D_{\un d}F^{\un d\ov c}{}_{\ov d}G^{\ov a\ov b\ov d\un b}\big)+G^{\ov b}{}_{\ov c}{}^{\un a}{}_{\ov d\un c}\big(-12G^{\ov a\ov c\un b\ov d\un c}+24G^{\ov a\ov c\un c\ov d\un b}+12G^{\ov a\ov d\un b\ov c\un c}-16\tilde G^{\ov c\ov d\un b\ov a\un c}+8G^{\un b\ov a\un c\ov c\ov d}\big)+G_{\ov c}{}^{\un b}{}_{\un c}\big(-\tfrac{1}{4}G^{\ov c\ov a\un c\ov b\un a}-\tfrac{25}{4}G^{\ov c\ov b\un a\ov a\un c}+\tfrac{1}{4}G^{\ov c\ov b\un c\ov a\un a}-\tfrac{23}{8}G^{\un a\ov b\ov a\ov c\un c}+2G^{\un a\ov c\un c\ov b\ov a}\big)+G^{\un a\ov a}{}_{\un c\ov c\ov d}\big(-12G^{\ov b\ov c\un b\ov d\un c}-6\tilde G^{\ov d\ov c\un c\ov b\un b}+\tfrac{11}{2}G^{\un c\ov d\ov c\ov b\un b}-3G^{\un b\ov b\un c\ov d\ov c}+\tfrac{11}{2}G^{\un c\ov b\un b\ov d\ov c}\big)+G_{\un c}{}^{\un a}{}_{\un d}\big(G^{\un c\ov b\ov a\un b\un d}+\tfrac{7}{4}G^{\un b\ov a\un d\ov b\un c}+\tfrac{1}{4}G^{\un c\ov a\un d\ov b\un b}-\tfrac{11}{4}G^{\un c\ov b\un b\ov a\un d}+\tfrac{3}{2}G^{\un d\ov b\un b\ov a\un c}\big)+G^{\ov b}{}_{\ov c\un c}\big(2G^{\un a\ov a\un c\ov c\un b}+2G^{\un a\ov c\un b\ov a\un c}-2G^{\un b\ov a\un c\ov c\un a}-2G^{\un b\ov c\un a\ov a\un c}\big)+G_{\ov c}{}^{\ov b\un b}{}_{\ov d\un c}\big(15G^{\ov c\ov a\un a\ov d\un c}-40G^{\ov c\ov d\un a\ov a\un c}-18\tilde G^{\ov d\ov a\un a\ov c\un c}-22G^{\un c\ov c\un a\ov d\ov a}\big)+G_{\ov c\ov d}{}^{\un b\ov b}{}_{\un c}\big(20G^{\ov c\ov d\un a\ov a\un c}-34G^{\ov c\ov d\un c\ov a\un a}+7G^{\un a\ov a\ov d\ov c\un c}+24G^{\un c\ov c\un a\ov d\ov a}\big)+G_{\ov c\ov d\un c}{}^{\ov a\un b}\big(14G^{\ov c\ov b\un c\ov d\un a}+28G^{\ov c\ov d\un a\ov b\un c}-14G^{\ov c\ov d\un c\ov b\un a}-24\tilde G^{\ov b\ov d\un a\ov c\un c}\big)+G_{\ov c\ov d\un c}{}^{\ov b\un b}\big(27G^{\ov c\ov a\un a\ov d\un c}+12G^{\ov c\ov d\un c\ov a\un a}-26G^{\un a\ov a\ov d\ov c\un c}-24G^{\un c\ov c\un a\ov d\ov a}\big)+G^{\ov a}{}_{\un c}{}^{\ov b}{}_{\un d}\big(D_{\un e}F^{\un a\un c}{}_{\un f}\{-D^{\un e}F^{\un b\un d\un f}+D^{\un f}F^{\un b\un d\un e}\}+D_{\un e}F^{\un a\un c\un e}D_{\un f}F^{\un b\un d\un f}+D_{\ov c}F^{\un a\un c}{}_{\un e}D^{\ov c}F^{\un b\un d\un e}\big)+G_{\ov c}{}^{\un a}{}_{\un c}\big(\tfrac{13}{4}G^{\ov c\ov b\un b\ov a\un c}-8G^{\un b\ov b\ov c\ov a\un c}-4G^{\un c\ov b\ov a\ov c\un b}-8G^{\un b\ov b\un c\ov c\ov a}\big)+G_{\ov c\un c}{}^{\un a}\big(3G^{\ov c\ov b\un b\ov a\un c}-\tfrac{13}{4}G^{\ov c\ov b\un c\ov a\un b}-4\tilde G^{\ov b\ov a\un c\ov c\un b}+2G^{\un c\ov c\un b\ov b\ov a}\big)+G^{\un b}{}_{\ov c\un c\ov d}{}^{\ov a}\big(-4G^{\ov c\ov b\un c\ov d\un a}-12G^{\ov c\ov d\un c\ov b\un a}-12\tilde G^{\ov b\ov d\un a\ov c\un c}+2G^{\un a\ov c\un c\ov b\ov d}\big)+G^{\un b\ov b}{}_{\un c\ov c\un d}\big(-28G^{\un a\ov c\ov a\un c\un d}+6G^{\un c\ov c\ov a\un a\un d}-14G^{\un a\ov a\un c\ov c\un d}+28G^{\un a\ov a\un d\ov c\un c}\big)+G_{\un c}{}^{\ov a}{}_{\un d\ov c}{}^{\un b}\big(-G^{\un a\ov b\ov c\un c\un d}+3G^{\un d\ov b\ov c\un a\un c}-4G^{\un c\ov b\un a\ov c\un d}+6G^{\un d\ov b\un a\ov c\un c}\big)+G_{\un c\ov c\un d}{}^{\ov b\un a}\big(-2G^{\un c\ov c\ov a\un d\un b}-16G^{\un b\ov a\un d\ov c\un c}-4G^{\un c\ov c\un b\ov a\un d}+22G^{\un d\ov c\un b\ov a\un c}\big)+F^{\ov a\un a}{}_{\un c}\big(-6D^{\ov b}F_{\un d\ov c\ov d}G^{\un b\ov c\un d\ov d\un c}+6D_{\un d}F^{\un b\ov b}{}_{\ov c}G^{\ov c\un d\un c}-D_{\un d}D^{\un b}F^{\un c}{}_{\ov c\ov d}G^{\ov c\ov d\ov b\un d}\big)+D_{\un c}F_{\un d}{}^{\ov b}{}_{\ov c}\big(F^{\un b\ov a}{}_{\ov d}G^{\un a\ov c\ov d\un c\un d}-\tfrac{7}{2}D^{\un d}F^{\un b\ov a\ov c}G^{\un a\un c}+3D_{\ov d}F^{\un b\ov a\ov c}\tilde G^{\ov d\un d\un a\un c}\big)+G^{\ov b}{}_{\ov c\ov d\un c}\big(\tfrac{13}{2}D^{\ov d}F^{\un b\ov c}{}_{\ov e}D^{\un c}F^{\un a\ov a\ov e}+\tfrac{3}{2}D^{\ov d}F^{\un b\un c}{}_{\un d}D^{\un d}F^{\un a\ov a\ov c}+20D^{\un c}F^{\un a\ov d}{}_{\ov e}D^{\ov e}F^{\un b\ov a\ov c}\big)+G^{\ov b\ov a}{}_{\un c}\big(-G^{\un a\un c\un b}+\tfrac{5}{8}G^{\un b\un a\un c}+\tfrac{3}{8}G^{\un b\un c\un a}\big)+G_{\ov c}{}^{\ov a}{}_{\un c}\big(2G^{\un b\ov b\ov c\un a\un c}+6G^{\un b\ov b\un a\ov c\un c}+2G^{\un b\ov c\un c\ov b\un a}\big)+G_{\ov c}{}^{\ov b}{}_{\un c\ov d}{}^{\un b}\big(10G^{\ov c\ov a\un c\ov d\un a}+12\tilde G^{\ov d\ov a\un a\ov c\un c}-37G^{\un a\ov d\ov a\ov c\un c}\big)+\tilde G_{\ov c\ov d\un c}{}^{\ov a\un a}\big(-3\tilde G^{\ov d\ov c\un c\ov b\un b}+6G^{\un c\ov d\ov c\ov b\un b}+6G^{\un c\ov b\un b\ov d\ov c}\big)+G_{\ov c\un c}{}^{\un b}\big(-2\tilde G^{\ov b\ov a\un a\ov c\un c}+\tfrac{29}{8}G^{\un a\ov b\ov a\ov c\un c}+2G^{\un a\ov c\un c\ov b\ov a}\big)+G^{\un b}{}_{\ov c}{}^{\ov a}{}_{\ov d\un c}\big(-12\tilde G^{\ov b\ov c\un a\ov d\un c}+2G^{\un a\ov b\ov c\ov d\un c}+4G^{\un a\ov d\un c\ov b\ov c}\big)+G^{\un b\ov a}{}_{\un c\ov c\ov d}\big(4\tilde G^{\ov d\ov c\un c\ov b\un a}+2G^{\un a\ov d\ov c\ov b\un c}+G^{\un a\ov b\un c\ov d\ov c}\big)+F^{\ov b}{}_{\un c\un d}\big(16D^{\ov a}F^{\un b}{}_{\ov c\ov d}G^{\un d\ov d\un a\ov c\un c}-4D^{\un a}F^{\ov a\un b}{}_{\un e}G^{\un d\un e\un c}\big)+D_{\un c}F_{\un d}{}^{\ov a}{}_{\ov c}\big(4D_{\un e}F^{\un a\un b\un e}G^{\ov b\un d\ov c\un c}-\tfrac{3}{2}D_{\ov d}F^{\un b\ov b\ov c}\tilde G^{\ov d\un d\un a\un c}\big)+D_{\ov c}F_{\un c}{}^{\ov a\ov b}\big(2D_{\un d}F^{\un a\un b}{}_{\un e}G^{\ov c\un d\un c\un e}-8D_{\ov d}F^{\ov c\un b}{}_{\un d}G^{\ov d\un c\un a\un d}\big)+G^{\ov a}{}_{\ov c\ov d\ov e}{}^{\un b}\big(-2G^{\ov b\ov d\ov c\ov e\un a}-4G^{\ov e\ov d\ov c\ov b\un a}\big)+G^{\ov b}{}_{\ov c\ov d\ov e}{}^{\un b}\big(G^{\ov a\ov d\ov c\ov e\un a}+2G^{\ov e\ov d\ov c\ov a\un a}\big)+G_{\ov c}{}^{\ov a\un b}\big(2G^{\ov b\ov c\un a}-2G^{\ov c\ov b\un a}\big)+G^{\ov a}{}_{\ov c\un c\ov d}{}^{\un b}\big(-8G^{\ov b\ov d\un c\ov c\un a}+8\tilde G^{\ov d\ov c\un c\ov b\un a}\big)+G_{\ov c}{}^{\ov a}{}_{\un c\ov d}{}^{\un b}\big(7G^{\un a\ov b\ov d\ov c\un c}-24G^{\un c\ov c\un a\ov b\ov d}\big)+\tilde G^{\ov b}{}_{\ov c}{}^{\un b}{}_{\ov d\un c}\big(18G^{\ov d\ov c\un c\ov a\un a}-8\tilde G^{\ov c\ov a\un a\ov d\un c}\big)+\tilde G^{\ov b}{}_{\ov c\un c\ov d}{}^{\un b}\big(24G^{\ov d\ov c\un a\ov a\un c}-16G^{\un a\ov d\un c\ov c\ov a}\big)+\tilde G_{\ov c}{}^{\ov a}{}_{\un c\ov d}{}^{\un b}\big(-24G^{\ov d\ov b\un c\ov c\un a}-12G^{\ov d\ov c\un c\ov b\un a}\big)+G^{\un b\ov b}{}_{\ov c\ov d\un c}\big(18\tilde G^{\ov c\ov a\un a\ov d\un c}-14G^{\un a\ov c\ov a\ov d\un c}\big)+G_{\un c\ov c\ov d}{}^{\ov b\un b}\big(-\tfrac{3}{2}G^{\un c\ov d\ov c\ov a\un a}-3G^{\un c\ov a\un a\ov d\ov c}\big)+G_{\un c}{}^{\ov b}{}_{\ov c}{}^{\un a}{}_{\un d}\big(-8G^{\un b\ov a\un d\ov c\un c}+G^{\un d\ov c\un b\ov a\un c}\big)+G_{\un c}{}^{\ov b}{}_{\ov c\un d}{}^{\un b}\big(4G^{\un c\ov c\ov a\un d\un a}+3G^{\un d\ov c\ov a\un a\un c}\big)+G_{\un c}{}^{\ov a\un a}{}_{\ov c\un d}\big(28G^{\un b\ov b\ov c\un d\un c}+8G^{\un c\ov b\ov c\un b\un d}\big)+F^{\ov a}{}_{\un c\un d}D^{\un b}D^{\un a}F^{\un c}{}_{\ov c\ov d}G^{\ov c\ov d\ov b\un d}+D^{\ov a}F^{\un a}{}_{\ov c\ov d}D^{\ov b}F_{\un c}{}^{\ov c\ov d}G^{\un b\un c}+2D^{\un b}F_{\un c}{}^{\ov b}{}_{\ov c}D_{\un d}F^{\un a\un d}{}_{\un e}G^{\ov a\un e\ov c\un c}+\tfrac{29}{16}D_{\un c}F^{\un b}{}_{\ov c\ov d}D_{\ov e}F^{\un a\ov c\ov d}G^{\ov a\ov b\ov e\un c}-\tfrac{1}{2}D_{\un c}F_{\un d}{}^{\ov a\ov b}D_{\ov c}F^{\un a\un b}{}_{\un e}\tilde G^{\ov c\un d\un c\un e}+\tfrac{5}{2}G_{\ov c\ov d\ov e}{}^{\ov a\un a}G^{\ov c\ov e\ov d\ov b\un b}+2G^{\ov a}{}_{\ov c}{}^{\un a}G^{\ov b\ov c\un b}+2G_{\ov c}{}^{\ov a\un a}G^{\ov c\ov b\un b}-12G_{\ov c}{}^{\ov a}{}_{\un c\ov d}{}^{\un a}G^{\un c\ov c\un b\ov b\ov d}+12\tilde G^{\ov b}{}_{\ov c}{}^{\un a}{}_{\ov d\un c}\tilde G^{\ov c\ov a\un b\ov d\un c}+\tfrac{1}{2}G^{\ov a\un a}{}_{\un c}G^{\ov b\un b\un c}-G^{\ov a\un b}{}_{\un c}G^{\ov b\un a\un c}-2G^{\un a\ov a}{}_{\ov c\un c\un d}G^{\un c\ov c\ov b\un d\un b}+4G^{\un b}{}_{\ov c}{}^{\ov a}{}_{\un c\un d}G^{\un a\ov b\un c\ov c\un d}-6G_{\un c\ov c}{}^{\ov b\un a}{}_{\un d}G^{\un b\ov a\un c\ov c\un d}-\tfrac{3}{2}G_{\un c}{}^{\ov a\un a}{}_{\ov c\ov d}G^{\un c\ov b\un b\ov d\ov c}\big]$\allowbreak\ 
$+F_{\un a\ov a\ov b}\big[F_{\un b}\big(F_{\ov c\un c\un d}\{D^{\ov c}F^{\un a\ov b}{}_{\ov d}\big[-\tfrac{9}{2}G^{\un d\ov a\un c\ov d\un b}-\tfrac{3}{2}G^{\un d\ov d\un b\ov a\un c}\big]+D^{\ov c}F_{\ov d}{}^{\un a\un b}\big[-\tfrac{3}{2}G^{\un d\ov b\ov a\ov d\un c}-\tfrac{3}{2}G^{\un d\ov d\un c\ov b\ov a}\big]+D^{\un c}F^{\un a\ov a}{}_{\ov d}\big[-\tfrac{1}{2}G^{\un d\ov b\ov d\ov c\un b}-\tfrac{1}{2}G^{\un d\ov c\un b\ov b\ov d}\big]+D_{\un e}D^{\un b}F^{\un c\ov a\ov b}\big[\tfrac{1}{4}G^{\ov c\un d\un a\un e}-\tfrac{1}{4}G^{\ov c\un e\un a\un d}\big]+G^{\ov b}{}_{\ov d}{}^{\ov c\un b}\big[6D^{\un d}D^{\un a}F^{\un c\ov a\ov d}-\tfrac{3}{2}D^{\un d}D^{\un c}F^{\un a\ov a\ov d}\big]+\tfrac{3}{2}D^{\ov c}F^{\un a\ov a}{}_{\ov d}G^{\un d\ov b\un b\ov d\un c}-D^{\ov c}F^{\un a\un b}{}_{\un e}G^{\un d\ov b\un e\ov a\un c}+4D^{\un d}F^{\un a\ov a}{}_{\ov d}G^{\ov c\ov d\un b\ov b\un c}-4D^{\un d}F^{\un a\ov c}{}_{\ov d}G^{\ov d\ov b\un b\ov a\un c}-2D^{\un d}F^{\un a\un b}{}_{\un e}G^{\ov c\ov b\un e\ov a\un c}+\tfrac{3}{2}D^{\un d}F^{\un a\un c}{}_{\un e}G^{\ov c\ov b\un b\ov a\un e}+D^{\un d}F^{\un b\ov c}{}_{\ov d}G^{\ov d\ov b\un a\ov a\un c}-3D_{\un e}F^{\un a\un d\un e}G^{\ov c\ov b\un b\ov a\un c}+\tfrac{1}{2}D^{\un a}D^{\un b}F^{\un c\ov a}{}_{\ov d}G^{\ov b\ov d\ov c\un d}-\tfrac{3}{2}D^{\un d}D_{\un e}F^{\un c\ov a\ov b}G^{\ov c\un e\un a\un b}+\tfrac{3}{4}D_{\un e}D^{\un e}F^{\un c\ov a\ov b}G^{\ov c\un d\un a\un b}\}+F_{\un c}\{D_{\ov c}F_{\ov d}{}^{\un a\un c}\big[2G^{\ov c\ov b\ov a\ov d\un b}+2G^{\ov d\ov b\ov a\ov c\un b}\big]+D^{\un c}D_{\ov c}F_{\un d}{}^{\ov a\ov b}\big[G^{\ov c\un b\un a\un d}-G^{\ov c\un d\un a\un b}\big]+D_{\un d}D_{\ov c}F^{\un c\ov a\ov b}\big[-2G^{\ov c\un b\un a\un d}+2G^{\ov c\un d\un a\un b}\big]+G^{\ov a}{}_{\ov c\ov d}{}^{\un b}\big[4D^{\un a}D^{\ov d}F^{\un c\ov b\ov c}-2D^{\un c}D^{\ov d}F^{\un a\ov b\ov c}\big]+G^{\ov b}{}_{\ov c\ov d}{}^{\un b}\big[-4D^{\ov d}D^{\un a}F^{\un c\ov a\ov c}+2D^{\ov d}D^{\un c}F^{\un a\ov a\ov c}\big]-6D_{\ov c}F^{\un a\ov a}{}_{\ov d}G^{\ov c\ov d\un b\ov b\un c}-2D_{\ov c}F^{\un a\un c}{}_{\un d}G^{\ov c\ov b\un b\ov a\un d}\}+F_{\un c\ov c\ov d}\{D_{\un d}F^{\ov b\un c\un d}\big[-\tfrac{3}{2}\tilde G^{\ov d\ov c\un b\ov a\un a}+\tfrac{3}{4}G^{\un b\ov d\ov c\ov a\un a}-\tfrac{3}{2}G^{\un a\ov a\un b\ov d\ov c}+\tfrac{3}{4}G^{\un b\ov a\un a\ov d\ov c}\big]+D_{\un d}D^{\ov b}F^{\un b\ov c\ov d}\big[G^{\ov a\un d\un a\un c}+\tfrac{1}{2}\tilde G^{\ov a\un c\un a\un d}\big]-D^{\un a}D^{\ov a}F_{\un d}{}^{\ov c\ov d}G^{\ov b\un b\un c\un d}+2D^{\un a}D^{\ov b}F_{\un d}{}^{\ov c\ov d}G^{\ov a\un d\un b\un c}+\tfrac{7}{2}D^{\un c}D_{\ov e}F^{\un a\ov b\ov c}G^{\ov a\ov d\ov e\un b}-\tfrac{1}{2}D_{\un d}D^{\ov a}F^{\un b\ov c\ov d}G^{\ov b\un a\un c\un d}-\tfrac{3}{2}D_{\un d}D^{\ov b}F^{\un d\ov c\ov d}G^{\ov a\un a\un b\un c}\}+F_{\ov c}{}^{\un b}{}_{\un c}\{D^{\ov c}F_{\ov d}{}^{\un a}{}_{\un d}\big[\tfrac{1}{2}G^{\un d\ov b\ov a\ov d\un c}+\tfrac{1}{2}G^{\un d\ov d\un c\ov b\ov a}\big]+D_{\un d}D_{\un e}F^{\un c\ov a\ov b}\big[-\tfrac{1}{2}G^{\ov c\un d\un a\un e}+\tfrac{1}{2}G^{\ov c\un e\un a\un d}\big]+D^{\un a}D_{\un d}F^{\un c\ov a}{}_{\ov d}G^{\ov b\ov d\ov c\un d}-\tfrac{3}{2}D_{\un d}D^{\ov c}F_{\ov d}{}^{\un a\un d}G^{\ov a\ov b\ov d\un c}\}+G_{\un c\ov c}{}^{\un b\ov b}{}_{\un d}\{-\tfrac{1}{2}F^{\un c\un d}{}_{\un e}D^{\un e}F^{\un a\ov a\ov c}-G^{\un a\ov c\ov a\un c\un d}-4G^{\un a\ov c\un c\ov a\un d}+G^{\un c\ov c\un a\ov a\un d}-\tfrac{1}{2}G^{\un c\ov c\un d\ov a\un a}+3G^{\un d\ov c\un c\ov a\un a}\}+F^{\un b}{}_{\un c\un d}\{D_{\un e}D_{\ov c}F^{\un c\ov a\ov b}\big[\tfrac{1}{2}G^{\ov c\un d\un a\un e}-\tfrac{1}{2}G^{\ov c\un e\un a\un d}\big]+\tfrac{1}{2}D^{\un a}F_{\un e}{}^{\ov b}{}_{\ov c}G^{\un c\ov c\un e\ov a\un d}-\tfrac{3}{2}D_{\un e}F_{\ov c}{}^{\un a\un e}\tilde G^{\ov b\ov a\un d\ov c\un c}+\tfrac{3}{2}D_{\un e}D_{\ov c}F^{\un e\ov a\ov b}G^{\ov c\un c\un a\un d}\}+G^{\ov a}{}_{\ov c\ov d}{}^{\un b}\{-6F^{\un a\ov b}{}_{\ov e}D_{\un c}D^{\ov d}F^{\un c\ov c\ov e}+6F^{\un a\ov c}{}_{\ov e}D_{\un c}D^{\ov d}F^{\un c\ov b\ov e}+6F^{\un a}{}_{\un c\un d}D^{\un c}D^{\ov d}F^{\un d\ov b\ov c}-\tfrac{9}{2}D^{\ov d}F^{\un a\ov b}{}_{\ov e}D_{\un c}F^{\un c\ov c\ov e}-4D^{\ov d}F_{\un c}{}^{\ov c}{}_{\ov e}D^{\un c}F^{\un a\ov b\ov e}\}+G^{\un a}{}_{\ov c\un c}{}^{\ov b}{}_{\ov d}\{-2\tilde G^{\ov d\ov a\un b\ov c\un c}+\tfrac{1}{2}G^{\un b\ov d\ov a\ov c\un c}-2G^{\un c\ov d\ov a\ov c\un b}+\tfrac{1}{2}G^{\un b\ov c\un c\ov d\ov a}-2G^{\un c\ov c\un b\ov d\ov a}\}+G_{\un c\ov c}{}^{\un b\ov b}{}_{\ov d}\{-2G^{\ov c\ov a\un c\ov d\un a}-\tilde G^{\ov d\ov a\un a\ov c\un c}+2\tilde G^{\ov d\ov a\un c\ov c\un a}+3G^{\un a\ov d\ov a\ov c\un c}-\tfrac{1}{2}G^{\un c\ov c\un a\ov d\ov a}\}+F^{\un a\un b}{}_{\un c}\{G^{\un c}{}_{\un d}\big[-\tfrac{3}{4}D_{\un e}D^{\un d}F^{\un e\ov a\ov b}+\tfrac{3}{8}D_{\un e}D^{\un e}F^{\un d\ov a\ov b}\big]-6D_{\un d}F_{\ov c\un e}{}^{\un d}G^{\ov c\ov b\un c\ov a\un e}+2D_{\un d}D_{\ov c}F^{\un c\ov b}{}_{\ov d}G^{\ov a\ov d\ov c\un d}\}+G^{\ov a\ov b}{}_{\ov c\un c}\{D_{\un d}F_{\ov d}{}^{\un a\un d}\big[\tfrac{3}{4}D^{\un b}F^{\un c\ov c\ov d}-\tfrac{3}{2}D^{\un c}F^{\un b\ov c\ov d}\big]-\tfrac{1}{2}D^{\ov c}F^{\un b}{}_{\ov d\ov e}D^{\un c}F^{\un a\ov d\ov e}-\tfrac{1}{2}D_{\un d}F_{\ov d}{}^{\un b\un c}D^{\ov d}F^{\ov c\un a\un d}\}+G^{\ov b}{}_{\ov c\ov d}{}^{\un b}\{D_{\un c}F^{\ov d}{}_{\un d}{}^{\un c}\big[6D^{\un a}F^{\un d\ov a\ov c}-\tfrac{3}{2}D^{\un d}F^{\un a\ov a\ov c}\big]+\tfrac{7}{2}D^{\ov d}F_{\un c}{}^{\ov c}{}_{\ov e}D^{\un a}F^{\un c\ov a\ov e}+3D_{\un c}F^{\un c\ov d}{}_{\ov e}D^{\ov e}F^{\un a\ov a\ov c}\}+G_{\un c}{}^{\ov b\un a}{}_{\ov c\un d}\{G^{\un c\ov c\ov a\un b\un d}-\tfrac{1}{2}G^{\un d\ov c\ov a\un b\un c}+\tfrac{9}{4}G^{\un b\ov c\un d\ov a\un c}-4G^{\un d\ov c\un b\ov a\un c}\}+G^{\un a}{}_{\un c\un d}\{-\tfrac{1}{4}G^{\un c\ov b\ov a\un b\un d}-\tfrac{5}{16}G^{\un b\ov b\un c\ov a\un d}-\tfrac{9}{16}G^{\un b\ov b\un d\ov a\un c}+G^{\un d\ov b\un b\ov a\un c}\}+F^{\un a}{}_{\un c\un d}\{G^{\un d}{}_{\un e}\big[\tfrac{1}{8}D^{\un c}D^{\un b}F^{\un e\ov a\ov b}-\tfrac{1}{4}D^{\un c}D^{\un e}F^{\un b\ov a\ov b}\big]+\tfrac{3}{2}D_{\un e}F_{\ov c}{}^{\un c\un e}G^{\ov c\ov b\un b\ov a\un d}\}+F_{\un c\un d\un e}\{D^{\un c}D_{\ov c}F^{\un d\ov a\ov b}\big[-\tfrac{3}{2}G^{\ov c\un b\un a\un e}+\tfrac{3}{2}G^{\ov c\un e\un a\un b}\big]+\tfrac{3}{2}D^{\un e}F^{\un a\ov b}{}_{\ov c}G^{\un c\ov a\un d\ov c\un b}\}+G^{\un a\ov b}{}_{\ov c\ov d\un c}\{-2\tilde G^{\ov c\ov a\un b\ov d\un c}+\tfrac{1}{2}G^{\un b\ov c\ov a\ov d\un c}+\tfrac{1}{2}G^{\un b\ov d\un c\ov c\ov a}\}+G_{\un c}{}^{\ov b}{}_{\ov c\ov d}{}^{\un b}\{-2G^{\ov d\ov a\un c\ov c\un a}+3G^{\un a\ov c\ov a\ov d\un c}-\tfrac{1}{2}G^{\un c\ov d\un a\ov c\ov a}\}+G_{\un c}{}^{\ov b\un b}{}_{\ov c\ov d}\{-\tfrac{1}{4}G^{\un c\ov d\ov c\ov a\un a}+G^{\un a\ov a\un c\ov d\ov c}-\tfrac{1}{4}G^{\un c\ov a\un a\ov d\ov c}\}+G^{\un a\ov b}{}_{\un c\ov c\un d}\{-3G^{\un c\ov c\ov a\un b\un d}+\tfrac{1}{2}G^{\un b\ov a\un c\ov c\un d}-3G^{\un c\ov a\un b\ov c\un d}\}+G_{\un c}{}^{\ov b\un b}{}_{\ov c\un d}\{3G^{\un d\ov c\ov a\un c\un a}-2G^{\un a\ov c\un c\ov a\un d}+\tfrac{3}{4}G^{\un c\ov c\un d\ov a\un a}\}+F^{\un a}{}_{\ov c\ov d}\{-\tfrac{1}{4}D_{\un c}D_{\ov e}F^{\un b\ov a\ov b}G^{\ov c\ov d\ov e\un c}-\tfrac{3}{4}D_{\un c}D_{\ov e}F^{\un c\ov c\ov d}G^{\ov a\ov b\ov e\un b}\}+D_{\ov c}F_{\un c\ov d\ov e}\{-\tfrac{9}{16}D^{\un a}F^{\un c\ov a\ov b}G^{\ov d\ov e\ov c\un b}-\tfrac{1}{2}D^{\un c}F^{\un a\ov d\ov e}G^{\ov a\ov b\ov c\un b}\}+G^{\ov a}{}_{\ov c\un c}\{-\tfrac{9}{4}G^{\un b\ov c\un c\ov b\un a}+6G^{\un c\ov c\un b\ov b\un a}\}+G_{\ov c}{}^{\ov b\un a}{}_{\ov d\un c}\{\tfrac{3}{2}G^{\un c\ov d\ov a\ov c\un b}+\tfrac{3}{2}G^{\un c\ov c\un b\ov d\ov a}\}+G_{\ov c}{}^{\ov b}{}_{\un c\ov d}{}^{\un b}\{-4G^{\un a\ov d\ov a\ov c\un c}-4G^{\un a\ov c\un c\ov d\ov a}\}+G_{\ov c\ov d\un c}{}^{\ov b\un a}\{2G^{\un c\ov d\ov a\ov c\un b}+2G^{\un c\ov c\un b\ov d\ov a}\}+G_{\ov c\un c}{}^{\un a}\{\tfrac{1}{4}G^{\un c\ov b\ov a\ov c\un b}+\tfrac{1}{4}G^{\un c\ov c\un b\ov b\ov a}\}+G^{\un a\ov b}{}_{\ov c\un c\un d}\{-G^{\un b\ov a\un c\ov c\un d}-3G^{\un c\ov a\un d\ov c\un b}\}+G_{\un c}{}^{\ov b}{}_{\ov c\un d}{}^{\un a}\{G^{\un b\ov c\un d\ov a\un c}-2G^{\un d\ov c\un b\ov a\un c}\}+G_{\un c}{}^{\ov a\un b}{}_{\ov c\ov d}\{-G^{\ov b\ov c\un a\ov d\un c}-\tfrac{1}{2}\tilde G^{\ov d\ov c\un c\ov b\un a}\}+G^{\un a\ov a}{}_{\un c}{}^{\ov b}{}_{\un d}\{-\tfrac{3}{16}G^{\un b\un c\un d}+\tfrac{7}{8}G^{\un c\un b\un d}\}+G_{\un c}{}^{\ov b\un b\ov a}{}_{\un d}\{-\tfrac{3}{16}G^{\un c\un a\un d}-G^{\un d\un c\un a}\}+\tfrac{1}{2}D^{\un a}F_{\un c}{}^{\ov a}{}_{\ov c}D^{\un b}F_{\ov d}{}^{\un c}{}_{\un d}G^{\ov b\ov c\ov d\un d}-\tfrac{13}{16}D_{\un c}F^{\un c\ov a\ov b}D_{\ov c}F^{\un a}{}_{\ov d\ov e}G^{\ov d\ov e\ov c\un b}-\tfrac{3}{2}G_{\ov c}{}^{\ov b\ov a}{}_{\ov d}{}^{\un a}G^{\ov d\ov c\un b}+6G^{\ov b}{}_{\ov c\un c}G^{\un a\ov c\ov a\un b\un c}+2\tilde G^{\ov b}{}_{\ov c}{}^{\un b}{}_{\ov d\un c}G^{\un c\ov d\un a\ov c\ov a}-4\tilde G^{\ov b}{}_{\ov c\un c\ov d}{}^{\un b}G^{\un a\ov d\un c\ov c\ov a}-2\tilde G_{\ov c}{}^{\ov a}{}_{\un c\ov d}{}^{\un b}G^{\un c\ov d\un a\ov b\ov c}-\tfrac{9}{16}G_{\ov c}{}^{\un b}{}_{\un c}G^{\un a\ov b\ov a\ov c\un c}+\tfrac{1}{8}G_{\un c}{}^{\ov b\ov a\un b}{}_{\un d}G^{\un c\un a\un d}-G_{\un c}{}^{\ov b}{}_{\ov c}{}^{\un a}{}_{\un d}G^{\un c\ov c\un b\ov a\un d}-G_{\un c}{}^{\ov b}{}_{\ov c}{}^{\un b}{}_{\un d}G^{\un a\ov c\un c\ov a\un d}-\tfrac{1}{4}G^{\un a\ov a}{}_{\un c\ov c\ov d}G^{\un b\ov b\un c\ov d\ov c}+G^{\un b\ov a}{}_{\un c\ov c\un d}G^{\un d\ov b\un c\ov c\un a}+\tfrac{5}{4}G^{\un b}{}_{\ov c\un c}{}^{\ov a}{}_{\un d}G^{\un d\ov c\un c\ov b\un a}\big)+F_{\un b\ov c\ov d}\big(F_{\ov e\un c\un d}\{D^{\ov e}F^{\ov b\un b\un c}\big[\tfrac{3}{4}G^{\un d\ov d\ov c\ov a\un a}-\tfrac{7}{2}G^{\un a\ov a\un d\ov d\ov c}+\tfrac{3}{4}G^{\un d\ov a\un a\ov d\ov c}\big]+G^{\ov a\ov d\ov e\un c}\big[-12D^{\un a}D^{\un b}F^{\un d\ov b\ov c}+4D^{\un a}D^{\un d}F^{\un b\ov b\ov c}+D^{\un d}D^{\un b}F^{\un a\ov b\ov c}\big]+D^{\ov a}F^{\ov e\un b\un d}\big[4G^{\ov b\ov d\un a\ov c\un c}-2\tilde G^{\ov d\ov c\un c\ov b\un a}\big]+\tfrac{7}{2}D^{\ov e}D^{\ov b}F^{\un c\ov c\ov d}G^{\ov a\un a\un b\un d}\}+G^{\ov d\ov a}{}_{\un c}\{2G^{\un a\ov b\ov c\un b\un c}+2G^{\un b\ov b\ov c\un a\un c}-2G^{\un c\ov b\ov c\un b\un a}+4G^{\un a\ov b\un c\ov c\un b}-G^{\un b\ov b\un a\ov c\un c}-G^{\un b\ov c\un c\ov b\un a}-\tfrac{5}{2}G^{\un c\ov b\un a\ov c\un b}-\tfrac{3}{2}G^{\un c\ov c\un b\ov b\un a}\}+G^{\un b}{}_{\ov e\un c}{}^{\ov d\ov a}\{20G^{\ov e\ov b\un a\ov c\un c}+12G^{\ov e\ov c\un c\ov b\un a}+2\tilde G^{\ov b\ov c\un a\ov e\un c}-12G^{\un a\ov b\ov c\ov e\un c}-4G^{\un a\ov e\un c\ov b\ov c}\}+F^{\ov a\un a}{}_{\un c}\{D^{\ov b}F_{\ov e}{}^{\un b}{}_{\un d}\big[2G^{\un d\ov d\ov c\ov e\un c}+2G^{\un d\ov e\un c\ov d\ov c}\big]+2D_{\ov e}F^{\ov b\un b}{}_{\un d}\tilde G^{\ov d\ov c\un c\ov e\un d}+\tfrac{1}{4}D_{\un d}D_{\un e}F^{\un c\ov c\ov d}\tilde G^{\ov b\un b\un d\un e}\}+G^{\ov c\ov d}{}_{\ov e\un c}\{-F^{\un a\un b}{}_{\un d}D^{\un d}D^{\ov e}F^{\un c\ov a\ov b}+2D^{\ov a}F^{\ov e\un b}{}_{\un d}D^{\un a}F^{\ov b\un c\un d}-2D^{\ov b}F^{\ov e\un b}{}_{\un d}D^{\un d}F^{\ov a\un a\un c}-3D_{\ov f}F^{\ov a\un b\un c}D^{\ov f}F^{\un a\ov b\ov e}\}+G_{\un c}{}^{\ov a\un b}{}_{\ov e}{}^{\ov c}\{-4\tilde G^{\ov d\ov e\un c\ov b\un a}+2G^{\un c\ov d\ov e\ov b\un a}-5G^{\un a\ov b\un c\ov d\ov e}+2G^{\un c\ov b\un a\ov d\ov e}\}+G_{\un c\ov e}{}^{\un a\ov d\ov a}\{16\tilde G^{\ov b\ov c\un c\ov e\un b}+24G^{\un b\ov b\ov c\ov e\un c}+16G^{\un b\ov e\un c\ov b\ov c}-4G^{\un c\ov e\un b\ov b\ov c}\}+F^{\ov b\un a}{}_{\un c}\{4D^{\ov a}D_{\ov e}F^{\un b\ov d}{}_{\ov f}G^{\ov c\ov f\ov e\un c}+2D^{\ov a}D_{\ov e}F_{\un d}{}^{\ov c\ov d}G^{\ov e\un d\un b\un c}+D_{\un d}D_{\un e}F^{\un c\ov c\ov d}G^{\ov a\un d\un b\un e}\}+F^{\un a\ov b}{}_{\ov e}\{D_{\un c}D^{\ov e}F_{\un d}{}^{\ov c\ov d}\big[-4G^{\ov a\un d\un b\un c}+\tfrac{1}{2}\tilde G^{\ov a\un b\un c\un d}\big]+\tfrac{7}{2}D_{\ov f}F^{\ov e\un b}{}_{\un c}G^{\ov a\ov d\ov c\ov f\un c}\}+D^{\un a}F_{\un c}{}^{\ov a\ov b}\{\tfrac{1}{8}F^{\un b}{}_{\un d\un e}G^{\un d\ov d\un c\ov c\un e}+\tfrac{5}{64}D^{\un b}F_{\un d}{}^{\ov c\ov d}G^{\un c\un d}+\tfrac{1}{4}D_{\un d}F^{\un d\ov c\ov d}G^{\un b\un c}\}+\tilde G^{\ov b\ov c\un a}{}_{\ov e\un c}\{4\tilde G^{\ov d\ov a\un b\ov e\un c}+6G^{\un b\ov d\ov a\ov e\un c}-8G^{\un c\ov e\un b\ov d\ov a}\}+G_{\un c}{}^{\ov b\ov a}{}_{\un d}{}^{\un b}\{-\tfrac{1}{4}G^{\un a\ov d\ov c\un c\un d}+\tfrac{1}{4}G^{\un c\ov d\ov c\un d\un a}-\tfrac{1}{4}G^{\un d\ov d\ov c\un c\un a}\}+G_{\un c}{}^{\ov a\un b\ov b}{}_{\ov e}\{-8\tilde G^{\ov d\ov c\un c\ov e\un a}-3G^{\un a\ov d\ov c\ov e\un c}-3G^{\un a\ov e\un c\ov d\ov c}\}+G^{\un a\ov a}{}_{\un c}{}^{\ov b}{}_{\un d}\{4G^{\un c\ov d\ov c\un b\un d}+6G^{\un b\ov d\un c\ov c\un d}-10G^{\un c\ov d\un b\ov c\un d}\}+F^{\un a}{}_{\un c\un d}\{D_{\un e}F^{\ov a\un b\un e}G^{\un c\ov b\un d\ov d\ov c}-\tfrac{1}{2}D_{\un e}D^{\ov b}F^{\un d\ov c\ov d}\tilde G^{\ov a\un b\un c\un e}\}+F^{\un b\ov d}{}_{\ov e}G^{\ov a\ov e}{}_{\ov f\un c}\big[10D^{\ov f}D^{\un a}F^{\un c\ov b\ov c}-\tfrac{17}{4}D^{\ov f}D^{\un c}F^{\un a\ov b\ov c}\big]+F_{\un c\ov e\ov f}\{2D^{\ov a}F^{\ov c\un b\un c}G^{\ov d\ov f\ov e\ov b\un a}-2D^{\ov a}D^{\un c}F^{\un b\ov d\ov e}G^{\ov c\ov f\ov b\un a}\}+D_{\un c}F^{\un c\ov a\ov b}\{\tfrac{3}{8}F^{\un b}{}_{\un d\un e}G^{\un d\ov d\un a\ov c\un e}+\tfrac{11}{64}D_{\un d}F^{\un d\ov c\ov d}G^{\un a\un b}\}+G^{\ov b\ov a}{}_{\un c}\{\tfrac{5}{8}F^{\un a\un b\un c}D_{\un d}F^{\un d\ov c\ov d}+\tfrac{3}{8}G^{\un b\ov d\ov c\un a\un c}\}+G_{\ov e}{}^{\ov b\un a\ov c}{}_{\un c}\{-10G^{\ov e\ov d\un b\ov a\un c}+40G^{\ov e\ov d\un c\ov a\un b}\}+G_{\ov e}{}^{\ov b}{}_{\un c}{}^{\ov a\un b}\{-\tfrac{5}{2}G^{\ov e\ov d\un c\ov c\un a}+2\tilde G^{\ov d\ov c\un a\ov e\un c}\}+G_{\ov e}{}^{\ov c}{}_{\un c}{}^{\ov b\un a}\{-17G^{\ov e\ov d\un b\ov a\un c}+12\tilde G^{\ov d\ov a\un c\ov e\un b}\}+G_{\un c}{}^{\ov b\ov c}{}_{\un d}{}^{\un b}\{-2G^{\un a\ov d\ov a\un c\un d}+3G^{\un d\ov d\ov a\un a\un c}\}+G^{\un b\ov a}{}_{\un c\ov e}{}^{\ov c}\{-5G^{\un c\ov d\ov e\ov b\un a}-5G^{\un c\ov b\un a\ov d\ov e}\}+G^{\un b\ov b}{}_{\un c}{}^{\ov d}{}_{\ov e}\{8\tilde G^{\ov e\ov c\un c\ov a\un a}+8G^{\un a\ov a\un c\ov e\ov c}\}+G_{\un c}{}^{\ov b}{}_{\un d}{}^{\ov a\un b}\{\tfrac{1}{2}G^{\un c\ov d\un d\ov c\un a}-\tfrac{1}{2}G^{\un d\ov d\un c\ov c\un a}\}+G_{\un c}{}^{\ov c}{}_{\un d}{}^{\ov b\un a}\{-5G^{\un c\ov d\un b\ov a\un d}+6G^{\un d\ov d\un b\ov a\un c}\}-2D^{\ov a}F^{\ov c\un b}{}_{\un c}D^{\ov b}F^{\ov d\un a}{}_{\un d}G^{\un c\un d}+\tfrac{13}{4}D_{\un c}F^{\un a\ov b}{}_{\ov e}D_{\ov f}F^{\un b\ov c\ov e}G^{\ov a\ov d\ov f\un c}-\tfrac{1}{2}G^{\ov b\ov a\un b}G^{\ov d\ov c\un a}-2G_{\ov e}{}^{\ov d}{}_{\un c}{}^{\ov c\un a}G^{\un b\ov e\un c\ov b\ov a}-16\tilde G^{\ov b\ov c}{}_{\un c\ov e}{}^{\un b}G^{\un a\ov e\un c\ov d\ov a}-\tilde G^{\ov d\ov c\un a}{}_{\ov e\un c}G^{\un c\ov e\un b\ov b\ov a}+4G^{\ov c\un b}{}_{\un c}G^{\un a\ov d\ov a\ov b\un c}+4G^{\ov d\un b}{}_{\un c}G^{\un a\ov a\un c\ov b\ov c}-12G^{\un a\ov b\ov c}{}_{\ov e\un c}G^{\un b\ov d\ov a\ov e\un c}-\tfrac{1}{2}G^{\un a\ov d\ov c}{}_{\ov e\un c}G^{\un b\ov b\ov a\ov e\un c}+\tfrac{1}{4}G^{\un a\ov b\ov a}{}_{\un c\un d}G^{\un b\ov c\un c\ov d\un d}+16G^{\un b\ov d\ov a}{}_{\un c\un d}G^{\un c\ov b\un a\ov c\un d}+4G_{\un c}{}^{\ov b\ov c}{}_{\un d}{}^{\un a}G^{\un c\ov d\ov a\un d\un b}+2G^{\un a\ov d}{}_{\un c}{}^{\ov c}{}_{\un d}G^{\un b\ov b\un c\ov a\un d}\big)+F_{\ov c\un b\un c}\big(F^{\ov c\un b}{}_{\un d}\{D_{\ov d}F_{\ov e}{}^{\un a\un d}\big[3G^{\ov d\ov b\ov a\ov e\un c}+2G^{\ov e\ov b\ov a\ov d\un c}\big]+G^{\ov a}{}_{\ov d\ov e}{}^{\un c}\big[8D^{\un a}D^{\ov e}F^{\un d\ov b\ov d}-2D^{\un d}D^{\ov e}F^{\un a\ov b\ov d}\big]+G^{\ov b}{}_{\ov d\ov e}{}^{\un c}\big[-4D^{\ov e}D^{\un a}F^{\un d\ov a\ov d}+2D^{\ov e}D^{\un d}F^{\un a\ov a\ov d}\big]+G_{\ov d\un e}{}^{\un a\un c}\big[-D^{\un d}D^{\ov d}F^{\un e\ov a\ov b}+4D^{\un e}D^{\ov d}F^{\un d\ov a\ov b}\big]\}+F_{\ov d}{}^{\un b}{}_{\un d}\{D^{\ov c}F_{\ov e}{}^{\un a\un d}\big[3G^{\ov d\ov b\ov a\ov e\un c}+\tfrac{3}{2}G^{\ov e\ov b\ov a\ov d\un c}\big]+G^{\ov b}{}_{\ov e}{}^{\ov d\un c}\big[-6D^{\ov c}D^{\un a}F^{\un d\ov a\ov e}+\tfrac{3}{2}D^{\ov c}D^{\un d}F^{\un a\ov a\ov e}\big]-4D^{\un a}F^{\ov c\un c}{}_{\un e}G^{\ov d\ov b\un e\ov a\un d}+\tfrac{3}{2}D^{\ov c}D_{\un e}F^{\un d\ov a\ov b}G^{\ov d\un e\un a\un c}\}+F_{\ov d}{}^{\un c}{}_{\un d}\{D^{\un d}F^{\un a\ov a}{}_{\ov e}\big[\tfrac{3}{2}G^{\ov c\ov b\ov e\ov d\un b}+2G^{\ov d\ov b\ov e\ov c\un b}\big]-\tfrac{3}{2}D^{\ov c}D^{\ov d}F_{\ov e}{}^{\un a\un b}G^{\ov a\ov b\ov e\un d}-4D^{\un a}D^{\ov c}F^{\un d\ov b}{}_{\ov e}G^{\ov a\ov e\ov d\un b}\}+G_{\ov d}{}^{\ov b}{}_{\un d}{}^{\ov a\un b}\{4G^{\un a\ov c\un c\ov d\un d}+16G^{\un c\ov c\un d\ov d\un a}-8G^{\un d\ov c\un c\ov d\un a}+8G^{\un d\ov d\un a\ov c\un c}\}+G^{\un c\ov b\un b\ov a}{}_{\un d}\{2F^{\ov c\un d}{}_{\un e}D_{\un f}F^{\un a\un e\un f}+F^{\ov c}{}_{\un e\un f}D^{\un f}F^{\un a\un d\un e}+F^{\un a\un d}{}_{\un e}D_{\un f}F^{\ov c\un e\un f}-2F_{\ov d}{}^{\un d}{}_{\un e}D^{\un e}F^{\un a\ov c\ov d}\}+G^{\un b}{}_{\un d}\{-F^{\un a\un d}{}_{\un e}D^{\un c}D^{\ov c}F^{\un e\ov a\ov b}+2D^{\ov a}F_{\ov d}{}^{\un c\un d}D^{\ov b}F^{\un a\ov c\ov d}-\tfrac{1}{2}D^{\un a}F^{\un c\ov a\ov c}D_{\un e}F^{\ov b\un d\un e}+\tfrac{1}{2}D^{\un c}F^{\un a\ov b\ov c}D_{\un e}F^{\ov a\un d\un e}\}+D^{\un c}F_{\un d\ov d\ov e}\{G^{\ov a\ov e\ov c\un b}\big[-7D^{\un a}F^{\un d\ov b\ov d}+3D^{\un d}F^{\un a\ov b\ov d}\big]-\tfrac{3}{4}D^{\ov c}F^{\ov d\un a\un b}G^{\ov a\ov b\ov e\un d}\}+G^{\ov b}{}_{\ov d\ov e}{}^{\ov c\un b}\{-G^{\un c\ov e\ov d\ov a\un a}+4G^{\un a\ov a\un c\ov e\ov d}-G^{\un c\ov a\un a\ov e\ov d}\}+G^{\ov a}{}_{\ov d\ov e}{}^{\un c}\{-10F^{\un a\ov b}{}_{\ov f}D^{\ov c}D^{\ov e}F^{\un b\ov d\ov f}+10F^{\un a\ov d}{}_{\ov f}D^{\ov c}D^{\ov e}F^{\un b\ov b\ov f}-\tfrac{17}{2}D^{\ov c}F^{\un b\ov d}{}_{\ov f}D^{\ov e}F^{\un a\ov b\ov f}\}+G^{\ov b}{}_{\ov d\ov e}{}^{\un c}\{D^{\ov c}F^{\ov e\un b}{}_{\un d}\big[-10D^{\un a}F^{\un d\ov a\ov d}+\tfrac{3}{2}D^{\un d}F^{\un a\ov a\ov d}\big]+7D^{\ov c}F^{\un b\ov e}{}_{\ov f}D^{\ov f}F^{\un a\ov a\ov d}\}+\tilde G_{\ov d}{}^{\ov a}{}_{\un d}{}^{\ov c\un c}\{-12G^{\un a\ov b\un d\ov d\un b}-6G^{\un a\ov d\un d\ov b\un b}-2G^{\un b\ov b\un a\ov d\un d}\}+G^{\un c}{}_{\un d}{}^{\un b}\{\tfrac{1}{8}G^{\un a\ov b\ov a\ov c\un d}+4G^{\un a\ov c\ov a\ov b\un d}+G^{\un d\ov b\ov a\ov c\un a}\}+F_{\ov d\un d\un e}\{\tfrac{3}{4}D^{\ov c}D^{\un b}F^{\un d\ov a\ov b}G^{\ov d\un e\un a\un c}-2D^{\un c}D^{\ov c}F^{\un d\ov a\ov b}G^{\ov d\un e\un a\un b}\}+G^{\ov c\ov b}{}_{\ov d\ov e}{}^{\un b}\{10G^{\un a\ov d\ov a\ov e\un c}-\tfrac{3}{2}G^{\un c\ov e\un a\ov d\ov a}\}+G_{\ov d}{}^{\ov b}{}_{\ov e}{}^{\ov c\un b}\{12G^{\un a\ov e\ov a\ov d\un c}-2G^{\un c\ov d\un a\ov e\ov a}\}+G_{\ov d\ov e}{}^{\ov a\ov c\un b}\{17G^{\ov d\ov b\un a\ov e\un c}-8G^{\un a\ov d\un c\ov b\ov e}\}+G^{\ov a\ov b}{}_{\ov d}{}^{\un c}\{-\tfrac{3}{4}F^{\un a}{}_{\ov e\ov f}D^{\ov c}D^{\ov d}F^{\un b\ov e\ov f}-\tfrac{11}{4}D^{\ov c}F_{\ov e}{}^{\un a}{}_{\un d}D^{\un b}F^{\un d\ov d\ov e}\}+G_{\ov d}{}^{\ov b\un b}\{2G^{\un a\ov d\ov a\ov c\un c}+2G^{\un a\ov c\un c\ov d\ov a}\}+G^{\un c\ov b\ov a\ov c}{}_{\un d}\{-\tfrac{1}{8}G^{\un a\un d\un b}+\tfrac{1}{4}G^{\un d\un a\un b}\}+G^{\un c\ov b}{}_{\ov d}{}^{\ov c}{}_{\un d}\{4G^{\un d\ov a\un a\ov d\un b}+8G^{\un d\ov d\un a\ov a\un b}\}+G^{\un c\ov c}{}_{\un d}{}^{\ov b\ov a}\{-G^{\un a\un d\un b}+\tfrac{1}{4}G^{\un d\un a\un b}\}+G^{\un c\ov c}{}_{\un d}{}^{\ov b}{}_{\ov d}\{-4G^{\un b\ov a\un a\ov d\un d}+8G^{\un d\ov d\un a\ov a\un b}\}+G^{\un c\ov c}{}_{\un d\ov d}{}^{\ov a}\{-24G^{\un a\ov b\un d\ov d\un b}+8G^{\un d\ov b\un a\ov d\un b}\}-2F^{\ov c}{}_{\un d\un e}D^{\un e}F^{\un a\ov a}{}_{\ov d}G^{\un c\ov d\un b\ov b\un d}+F_{\un d\un e\un f}D^{\un e}F^{\un a\un c\un f}G^{\ov c\ov b\un d\ov a\un b}-2D^{\un b}F^{\un a\ov a}{}_{\ov d}D^{\un c}F_{\un d}{}^{\ov c}{}_{\ov e}G^{\ov b\ov d\ov e\un d}+\tfrac{1}{4}D^{\un c}F^{\un b}{}_{\ov d\ov e}D_{\un d}F^{\un a\ov d\ov e}G^{\ov a\ov b\ov c\un d}-2D_{\un d}F^{\un c\ov c}{}_{\ov d}D^{\ov d}F_{\ov e}{}^{\un a\un d}G^{\ov a\ov b\ov e\un b}-7G^{\ov c}{}_{\ov d}{}^{\ov a}{}_{\ov e}{}^{\un b}G^{\un a\ov e\un c\ov b\ov d}-\tfrac{17}{4}G^{\ov c\ov a\un b}{}_{\ov d\un d}G^{\un c\ov d\un d\ov b\un a}-G^{\ov c}{}_{\un d}{}^{\un b}G^{\un c\ov b\ov a\un d\un a}+\tfrac{3}{8}G^{\un a\ov b\ov a\ov c}{}_{\un d}G^{\un c\un b\un d}-\tfrac{1}{2}G_{\un d}{}^{\ov b\ov a\ov c\un b}G^{\un c\un a\un d}-6G_{\un d\ov d}{}^{\ov a\ov c\un b}G^{\un c\ov b\un a\ov d\un d}+16G^{\un a\ov c}{}_{\un d}{}^{\ov b}{}_{\ov d}G^{\un c\ov d\un d\ov a\un b}+2G_{\un d}{}^{\ov c\un c}{}_{\ov d}{}^{\ov a}G^{\un b\ov b\un a\ov d\un d}\big)+G^{\ov a}{}_{\ov c\ov d\un b}\big(D_{\un c}F^{\un b\ov d}{}_{\ov e}\{6G^{\ov e\ov b\un a\ov c\un c}+16G^{\ov e\ov c\un c\ov b\un a}+12\tilde G^{\ov b\ov c\un a\ov e\un c}+4G^{\un c\ov b\ov c\ov e\un a}-11G^{\un a\ov e\un c\ov b\ov c}+6G^{\un c\ov e\un a\ov b\ov c}\}+D^{\un a}F_{\un c}{}^{\ov b}{}_{\ov e}\{37G^{\ov d\ov e\un b\ov c\un c}-\tfrac{7}{2}G^{\ov d\ov e\un c\ov c\un b}-18\tilde G^{\ov e\ov c\un c\ov d\un b}+27G^{\un c\ov e\ov c\ov d\un b}+15G^{\un c\ov d\un b\ov e\ov c}\}+D^{\ov d}F_{\ov e}{}^{\un a}{}_{\un c}\{\tfrac{11}{2}G^{\un b\ov b\ov c\ov e\un c}-3G^{\un c\ov b\ov c\ov e\un b}+\tfrac{11}{2}G^{\un b\ov e\un c\ov b\ov c}-3G^{\un c\ov e\un b\ov b\ov c}\}+D^{\un a}F_{\un c}{}^{\ov d}{}_{\ov e}\{-4G^{\un b\ov b\ov c\ov e\un c}+6G^{\un c\ov b\ov c\ov e\un b}-4G^{\un b\ov e\un c\ov b\ov c}+6G^{\un c\ov e\un b\ov b\ov c}\}+D_{\un c}F^{\un a\un b}{}_{\un d}\{-2G^{\un c\ov b\ov c\ov d\un d}+2G^{\un d\ov b\ov c\ov d\un c}-2G^{\un c\ov d\un d\ov b\ov c}+2G^{\un d\ov d\un c\ov b\ov c}\}+D_{\ov e}D^{\ov d}F_{\un c}{}^{\ov b\ov c}\{8G^{\ov e\un a\un b\un c}+8G^{\ov e\un c\un a\un b}+14\tilde G^{\ov e\un b\un a\un c}+3\tilde G^{\ov e\un c\un a\un b}\}+G^{\ov b\ov c}{}_{\ov e\un c}\{-3D^{\ov e}D^{\un b}F^{\ov d\un a\un c}+\tfrac{3}{2}D^{\ov e}D^{\un c}F^{\ov d\un a\un b}-2D^{\un a}D^{\un c}F^{\un b\ov d\ov e}\}+D^{\ov b}F^{\un a}{}_{\ov e\ov f}\{4G^{\ov c\ov f\ov e\ov d\un b}+\tfrac{7}{2}G^{\ov d\ov f\ov e\ov c\un b}\}+D^{\ov d}F^{\un b}{}_{\un c\un d}\{10G^{\un a\ov b\un c\ov c\un d}-\tfrac{3}{2}G^{\un c\ov b\un a\ov c\un d}\}+D_{\un c}F^{\un a\ov b}{}_{\ov e}\{-11G^{\un c\ov e\ov c\ov d\un b}-9G^{\un c\ov d\un b\ov e\ov c}\}+D_{\ov e}F^{\un a\un b}{}_{\un c}\{3G^{\ov d\ov b\ov c\ov e\un c}+2G^{\ov e\ov b\ov c\ov d\un c}\}+G^{\ov d\ov b\un a}{}_{\ov e\un c}\{-\tfrac{67}{4}D^{\un b}F^{\un c\ov c\ov e}-2D^{\un c}F^{\un b\ov c\ov e}\}+G^{\ov c}{}_{\un c}{}^{\un b}\{-8D^{\un a}F^{\un c\ov b\ov d}+4D^{\un c}F^{\un a\ov b\ov d}\}+G^{\un a}{}_{\un c}\{\tfrac{15}{16}D^{\ov d}D^{\un b}F^{\un c\ov b\ov c}+2D^{\un b}D^{\ov d}F^{\un c\ov b\ov c}\}-4F^{\un a\ov b\ov d}D^{\ov c}F_{\un c\ov e\ov f}D^{\un c}F^{\un b\ov e\ov f}-8D^{\ov c}F^{\un a}{}_{\ov e\ov f}G^{\ov b\ov f\ov e\ov d\un b}+7D^{\ov d}F^{\ov b\un b}{}_{\un c}G^{\ov c\un a\un c}-\tfrac{7}{2}D^{\ov d}F^{\ov c\un b}{}_{\un c}G^{\ov b\un a\un c}-7D^{\ov d}F_{\un c}{}^{\ov c}{}_{\ov e}G^{\un a\ov b\un c\ov e\un b}+14D^{\un a}F_{\un c}{}^{\ov c}{}_{\ov e}G^{\un c\ov b\ov e\ov d\un b}+16D^{\un b}F_{\un c}{}^{\ov d}{}_{\ov e}G^{\ov e\ov b\un c\ov c\un a}+16D_{\un c}F^{\un a\ov c}{}_{\ov e}\tilde G^{\ov b\ov e\un c\ov d\un b}-D_{\un c}F^{\un c\ov d}{}_{\ov e}G^{\un b\ov e\un a\ov b\ov c}+3D_{\ov e}F^{\ov d\un a}{}_{\un c}G^{\un c\ov b\ov c\ov e\un b}+\tfrac{17}{2}D_{\ov e}F^{\un a\ov b}{}_{\ov f}G^{\ov d\ov f\ov c\ov e\un b}+17D_{\ov e}F^{\un a\ov c}{}_{\ov f}G^{\ov d\ov b\ov f\ov e\un b}-\tfrac{7}{2}D^{\ov d}D^{\ov c}F^{\un b}{}_{\ov e\ov f}G^{\ov e\ov f\ov b\un a}+4D^{\un a}D_{\un c}F_{\un d}{}^{\ov b\ov c}G^{\ov d\un c\un b\un d}+4D^{\un b}D_{\un c}F^{\un a\ov c}{}_{\ov e}G^{\ov b\ov e\ov d\un c}+2D_{\un c}D^{\ov d}F^{\un a\ov b\ov c}G^{\un b\un c}+\tfrac{3}{2}D_{\ov e}D^{\ov d}F^{\un a\ov b}{}_{\ov f}G^{\ov c\ov f\ov e\un b}\big)+F_{\un b\un c\un d}\big(G^{\un c\ov b\un d}{}_{\ov c\ov d}\{G^{\ov a\ov d\un a\ov c\un b}-\tfrac{1}{2}\tilde G^{\ov d\ov c\un b\ov a\un a}+\tfrac{1}{4}G^{\un b\ov d\ov c\ov a\un a}-\tfrac{1}{2}G^{\un a\ov a\un b\ov d\ov c}+\tfrac{1}{4}G^{\un b\ov a\un a\ov d\ov c}\}+G^{\un c}{}_{\ov c}{}^{\un d}{}_{\ov d}{}^{\ov a}\{-\tfrac{3}{2}G^{\ov c\ov b\un a\ov d\un b}+2G^{\ov c\ov b\un b\ov d\un a}-\tilde G^{\ov b\ov d\un a\ov c\un b}+2\tilde G^{\ov b\ov d\un b\ov c\un a}+G^{\un a\ov c\un b\ov b\ov d}\}+G^{\ov b}{}_{\ov c}{}^{\un d}\{-2G^{\un b\ov a\un a\ov c\un c}+2G^{\un b\ov a\un c\ov c\un a}+2G^{\un b\ov c\un a\ov a\un c}-4G^{\un b\ov c\un c\ov a\un a}\}+\tilde G_{\ov c}{}^{\ov a\un d}{}_{\ov d}{}^{\un c}\{-12G^{\ov d\ov c\un b\ov b\un a}+16G^{\un a\ov d\un b\ov b\ov c}-8G^{\un b\ov d\un a\ov b\ov c}\}+F^{\un a\un b}{}_{\un e}G^{\un e}{}_{\un f}\big[-\tfrac{1}{8}D^{\un c}D^{\un d}F^{\un f\ov a\ov b}+\tfrac{1}{4}D^{\un c}D^{\un f}F^{\un d\ov a\ov b}\big]+G^{\ov b\ov a\un d}\{-\tfrac{1}{2}G^{\un b\un a\un c}-G^{\un b\un c\un a}\}+G_{\ov c}{}^{\ov b\un b}{}_{\ov d}{}^{\un d}\{40G^{\ov c\ov a\un c\ov d\un a}-20G^{\ov c\ov d\un c\ov a\un a}\}+G_{\ov c}{}^{\ov b\un c}{}_{\ov d}{}^{\un d}\{20G^{\un a\ov c\un b\ov d\ov a}-24G^{\un b\ov c\un a\ov d\ov a}\}+G_{\ov c}{}^{\un b\un a}\{-\tilde G^{\ov b\ov a\un d\ov c\un c}-\tfrac{1}{4}G^{\un c\ov c\un d\ov b\ov a}\}+G^{\un c}{}_{\ov c}{}^{\ov a\un d}{}_{\un e}\{-G^{\un a\ov b\un e\ov c\un b}+\tfrac{1}{2}G^{\un e\ov b\un a\ov c\un b}\}+G^{\un c}{}_{\ov c}{}^{\un d\ov b}{}_{\ov d}\{-2G^{\ov c\ov d\un b\ov a\un a}+\tfrac{1}{2}G^{\un b\ov c\un a\ov d\ov a}\}+G^{\un b}{}_{\un e}{}^{\un d}\{\tfrac{25}{8}G^{\un a\ov b\un e\ov a\un c}-\tfrac{41}{16}G^{\un e\ov b\un a\ov a\un c}\}+\tfrac{1}{2}F^{\un a}{}_{\un e\un f}D^{\un c}F_{\ov c}{}^{\un d\un e}G^{\ov c\ov b\un b\ov a\un f}-\tfrac{1}{2}F^{\un b}{}_{\un e\un f}D^{\un c}D_{\ov c}F^{\un d\ov a\ov b}G^{\ov c\un e\un a\un f}+\tfrac{1}{2}F^{\un d}{}_{\un e\un f}D^{\un c}D_{\ov c}F^{\un e\ov a\ov b}G^{\ov c\un b\un a\un f}+\tfrac{1}{2}G_{\ov c}{}^{\ov b\ov a}{}_{\ov d}{}^{\un a}G^{\un c\ov d\un d\ov c\un b}+6G^{\ov b}{}_{\ov c}{}^{\un a}G^{\un b\ov a\un c\ov c\un d}-2G_{\ov c}{}^{\ov a\un d}G^{\un b\ov c\un c\ov b\un a}-4G_{\ov c}{}^{\ov b\un a}G^{\un b\ov c\un d\ov a\un c}+2G_{\ov c}{}^{\ov b\un c}G^{\un b\ov c\un a\ov a\un d}-2G_{\ov c}{}^{\ov b\un d}G^{\un b\ov c\ov a\un c\un a}+12G_{\ov c}{}^{\ov a\un b}{}_{\ov d}{}^{\un a}\tilde G^{\ov b\ov d\un d\ov c\un c}+34G_{\ov c}{}^{\ov a\un c}{}_{\ov d}{}^{\un b}G^{\ov c\ov b\un a\ov d\un d}+24G_{\ov c}{}^{\ov a\un d}{}_{\ov d}{}^{\un b}\tilde G^{\ov b\ov d\un c\ov c\un a}-2G_{\ov c}{}^{\ov b\un a\ov a\un c}G^{\ov c\un b\un d}-\tfrac{25}{4}G_{\ov c}{}^{\ov b\un b\ov a\un d}G^{\ov c\un c\un a}-40G_{\ov c\ov d}{}^{\un a\ov b\un c}G^{\ov c\ov d\un d\ov a\un b}-34G_{\ov c\ov d}{}^{\un b\ov a\un d}G^{\ov c\ov d\un c\ov b\un a}-20G_{\ov c\ov d}{}^{\un c\ov a\un d}G^{\un a\ov c\un b\ov b\ov d}-2G^{\un a}{}_{\ov c}{}^{\ov a\un b}{}_{\un e}G^{\un c\ov b\un d\ov c\un e}-\tfrac{1}{8}G^{\un c\ov b\ov a\un d}{}_{\un e}G^{\un b\un a\un e}-G^{\un c\ov b}{}_{\ov c}{}^{\un d}{}_{\un e}G^{\un b\ov a\un a\ov c\un e}+G^{\un c}{}_{\ov c}{}^{\ov a}{}_{\un e}{}^{\un a}G^{\un d\ov b\un e\ov c\un b}+3G_{\un e}{}^{\ov b}{}_{\ov c}{}^{\un d\un a}G^{\un c\ov a\un e\ov c\un b}-\tfrac{3}{2}G^{\un b\ov b}{}_{\un e}{}^{\ov a\un d}G^{\un e\un a\un c}-2G^{\un b}{}_{\ov c}{}^{\un c\ov a}{}_{\un e}G^{\un e\ov b\un a\ov c\un d}+G^{\un b}{}_{\ov c}{}^{\un c\ov b}{}_{\un e}G^{\un e\ov c\un a\ov a\un d}+\tfrac{3}{4}G^{\un b}{}_{\ov c\un e}{}^{\ov b\un a}G^{\un c\ov a\un d\ov c\un e}+\tfrac{1}{2}G^{\un c}{}_{\ov c\un e}{}^{\ov b\un a}G^{\un d\ov a\un e\ov c\un b}\big)+G_{\un b\un c}\big(F^{\un a\ov b}{}_{\ov c}\{D^{\ov a}F_{\ov d}{}^{\un c}{}_{\un d}D^{\ov c}F^{\ov d\un b\un d}+\tfrac{1}{2}D_{\un d}F^{\ov a\un b\un d}D_{\un e}F^{\ov c\un c\un e}+\tfrac{3}{2}D_{\ov d}F^{\ov a\un b}{}_{\un d}D^{\ov d}F^{\ov c\un c\un d}\}+D_{\un d}F^{\un a\un c}{}_{\un e}\{\tfrac{1}{4}G^{\un b\ov b\ov a\un d\un e}-\tfrac{1}{2}G^{\un d\ov b\ov a\un e\un b}+\tfrac{1}{2}G^{\un e\ov b\ov a\un d\un b}\}+F^{\un a}{}_{\un d\un e}\{2D^{\ov a}F_{\ov c}{}^{\un c\un d}D^{\ov b}F^{\ov c\un b\un e}+3D_{\ov c}F^{\ov a\un b\un d}D^{\ov c}F^{\ov b\un c\un e}\}+D^{\un a}F_{\un d}{}^{\ov a\ov b}\{\tfrac{7}{64}G^{\un c\un b\un d}+\tfrac{3}{64}G^{\un c\un d\un b}\}+D^{\un c}F^{\un a}{}_{\un d\un e}\{-G^{\un b\ov b\un d\ov a\un e}+\tfrac{3}{4}G^{\un d\ov b\un b\ov a\un e}\}+D_{\un d}F^{\un a\ov a}{}_{\ov c}\{-G^{\un c\ov b\ov c\un b\un d}+\tfrac{1}{4}G^{\un b\ov c\un c\ov b\un d}\}+D_{\un d}F^{\un a\ov b}{}_{\ov c}\{-\tfrac{23}{4}G^{\un c\ov c\un d\ov a\un b}+\tfrac{13}{4}G^{\un d\ov c\un b\ov a\un c}\}+D_{\un d}F^{\un d\ov a\ov b}\{\tfrac{9}{64}G^{\un c\un a\un b}+\tfrac{13}{64}G^{\un c\un b\un a}\}+D_{\un d}F_{\ov c}{}^{\un a\un d}\{-\tfrac{1}{4}G^{\un b\ov b\ov a\ov c\un c}-\tfrac{1}{4}G^{\un b\ov c\un c\ov b\ov a}\}+D_{\ov c}F^{\un a\un c}{}_{\un d}\{\tfrac{7}{8}G^{\ov c\ov b\un b\ov a\un d}-\tfrac{3}{4}G^{\un b\ov b\ov a\ov c\un d}\}+D_{\ov c}F_{\ov d}{}^{\un a\un c}\{-\tfrac{3}{8}G^{\ov c\ov b\ov a\ov d\un b}-\tfrac{7}{16}G^{\ov d\ov b\ov a\ov c\un b}\}+D^{\un b}D_{\ov c}F_{\un d}{}^{\ov a\ov b}\{-G^{\ov c\un c\un a\un d}+G^{\ov c\un d\un a\un c}\}+D_{\un d}D_{\ov c}F^{\un b\ov a\ov b}\{G^{\ov c\un c\un a\un d}-G^{\ov c\un d\un a\un c}\}+G^{\ov b}{}_{\ov c\ov d}{}^{\un b}\{\tfrac{7}{8}D^{\ov d}D^{\un a}F^{\un c\ov a\ov c}-\tfrac{7}{16}D^{\ov d}D^{\un c}F^{\un a\ov a\ov c}\}+\tilde G^{\ov b\un b}{}_{\un d\un e}\{\tfrac{1}{2}D^{\un d}D^{\un a}F^{\ov a\un c\un e}+\tfrac{1}{4}D^{\un d}D^{\un e}F^{\ov a\un a\un c}\}+\tilde G_{\ov c}{}^{\un a\un b}{}_{\un d}\{-D^{\un c}D^{\ov c}F^{\un d\ov a\ov b}+\tfrac{9}{16}D^{\un d}D^{\ov c}F^{\un c\ov a\ov b}\}+\tilde G_{\ov c\un d}{}^{\un a\un b}\{\tfrac{3}{4}D^{\ov c}D^{\un c}F^{\un d\ov a\ov b}-\tfrac{3}{8}D^{\ov c}D^{\un d}F^{\un c\ov a\ov b}\}+2F^{\un a}{}_{\ov c\ov d}D^{\ov a}F^{\ov c\un c}{}_{\un d}D^{\ov b}F^{\ov d\un b\un d}+\tfrac{5}{8}D^{\un a}F^{\un b\ov a}{}_{\ov c}G^{\ov b\ov c\un c}+D^{\un a}F^{\un c\ov b}{}_{\ov c}G^{\ov c\ov a\un b}+\tfrac{1}{4}D^{\un a}F_{\un d}{}^{\ov a}{}_{\ov c}G^{\un b\ov b\un c\ov c\un d}+\tfrac{1}{2}D^{\un a}F_{\un d}{}^{\ov b}{}_{\ov c}G^{\un b\ov c\un c\ov a\un d}+\tfrac{1}{4}D^{\un b}F^{\un a\ov a}{}_{\ov c}G^{\ov c\ov b\un c}+\tfrac{1}{4}D^{\un b}F^{\un a\un c}{}_{\un d}G^{\ov b\ov a\un d}+\tfrac{1}{4}D_{\un d}F^{\un a\un d}{}_{\un e}G^{\un b\ov b\un c\ov a\un e}+\tfrac{3}{8}D_{\un d}F_{\ov c}{}^{\un b\un d}G^{\un a\ov b\ov a\ov c\un c}+2D_{\ov c}F^{\un a\ov a}{}_{\ov d}\tilde G^{\ov b\ov d\un b\ov c\un c}-\tfrac{11}{4}D_{\ov c}F^{\un a\ov b}{}_{\ov d}G^{\ov c\ov d\un c\ov a\un b}+D_{\un d}D_{\un e}F^{\ov b\un a\un c}G^{\ov a\un d\un b\un e}\big)+D_{\un b}F_{\un c\ov c\ov d}\big(G^{\ov c\un c\un a}{}_{\un d}\{-12G^{\ov d\ov b\un b\ov a\un d}+6\tilde G^{\ov b\ov a\un d\ov d\un b}+3G^{\un b\ov b\ov a\ov d\un d}-\tfrac{11}{2}G^{\un d\ov b\ov a\ov d\un b}+3G^{\un b\ov d\un d\ov b\ov a}-\tfrac{11}{2}G^{\un d\ov d\un b\ov b\ov a}\}+G^{\ov b}{}_{\ov e}{}^{\ov d\un a}\{4\tilde G^{\ov e\ov a\un b\ov c\un c}-2G^{\un b\ov e\ov a\ov c\un c}+2G^{\un c\ov e\ov a\ov c\un b}-2G^{\un b\ov c\un c\ov e\ov a}+2G^{\un c\ov c\un b\ov e\ov a}\}+G^{\ov d\un b\un a}{}_{\un d}\{6\tilde G^{\ov b\ov a\un d\ov c\un c}+\tfrac{11}{2}G^{\un c\ov b\ov a\ov c\un d}-6G^{\un d\ov b\ov a\ov c\un c}+\tfrac{11}{2}G^{\un c\ov c\un d\ov b\ov a}-6G^{\un d\ov c\un c\ov b\ov a}\}+G^{\ov a\un b\un c}{}_{\un d}\{6\tilde G^{\ov d\ov c\un d\ov b\un a}-\tfrac{11}{2}G^{\un d\ov d\ov c\ov b\un a}+6G^{\un a\ov b\un d\ov d\ov c}-\tfrac{11}{2}G^{\un d\ov b\un a\ov d\ov c}\}+\tilde G^{\ov d\un a\un b}{}_{\un d}\{\tfrac{3}{2}G^{\un c\ov b\ov a\ov c\un d}-\tfrac{1}{2}G^{\un d\ov b\ov a\ov c\un c}+\tfrac{3}{2}G^{\un c\ov c\un d\ov b\ov a}-\tfrac{1}{2}G^{\un d\ov c\un c\ov b\ov a}\}+\tilde G^{\ov c\un a\un c}{}_{\un d}\{8\tilde G^{\ov b\ov a\un d\ov d\un b}-\tfrac{3}{2}G^{\un d\ov b\ov a\ov d\un b}-\tfrac{3}{2}G^{\un d\ov d\un b\ov b\ov a}\}+G^{\un b\ov b}{}_{\un d}{}^{\ov d\ov c}\{G^{\ov a\un a\un c\un d}+2G^{\ov a\un d\un a\un c}+2\tilde G^{\ov a\un c\un a\un d}\}+G^{\ov a\ov b}{}_{\ov e}{}^{\un b}\{\tfrac{7}{16}G^{\ov e\ov c\un a\ov d\un c}+3G^{\un c\ov d\ov e\ov c\un a}\}+G^{\ov b}{}_{\ov e}{}^{\ov d\un b}\{12\tilde G^{\ov e\ov a\un a\ov c\un c}-12G^{\un a\ov c\un c\ov e\ov a}\}+G^{\ov b}{}_{\ov e}{}^{\ov d\un c}\{-16G^{\ov c\ov a\un b\ov e\un a}+15G^{\un a\ov e\ov a\ov c\un b}\}+G_{\un d}{}^{\ov b\un b\ov d\ov c}\{-G^{\ov a\un a\un c\un d}-3G^{\ov a\un d\un a\un c}\}-G^{\ov a\ov b\ov c\un b}G^{\ov d\un c\un a}-G^{\ov a\ov b\ov d\un c}G^{\ov c\un b\un a}+8G^{\ov a}{}_{\ov e}{}^{\ov c\un a}\tilde G^{\ov b\ov e\un c\ov d\un b}+\tfrac{95}{4}G^{\ov b\ov c}{}_{\ov e}{}^{\un b}G^{\ov e\ov d\un c\ov a\un a}-10G^{\ov b\ov c}{}_{\ov e}{}^{\un c}G^{\ov e\ov d\un b\ov a\un a}-4G^{\ov d\ov b\un a\ov a}{}_{\un d}G^{\ov c\un c\un b\un d}+2G^{\ov d\ov b\un c\ov a}{}_{\un d}\tilde G^{\ov c\un b\un a\un d}-4\tilde G^{\ov b\ov a}{}_{\un d}{}^{\ov d\un c}\tilde G^{\ov c\un a\un b\un d}-G^{\ov a}{}_{\un d}{}^{\un b\un c}G^{\un a\ov b\un d\ov d\ov c}\big)+F^{\un a\ov b}{}_{\ov c}\big(G_{\un b}{}^{\ov a}{}_{\un c\ov d\un d}\{-4G^{\un b\ov c\ov d\un c\un d}+2G^{\un d\ov c\ov d\un b\un c}+G^{\un b\ov c\un c\ov d\un d}-4G^{\un b\ov c\un d\ov d\un c}-G^{\un c\ov c\un b\ov d\un d}+8G^{\un c\ov c\un d\ov d\un b}-2G^{\un d\ov c\un c\ov d\un b}+13G^{\un d\ov d\un b\ov c\un c}-12G^{\un d\ov d\un c\ov c\un b}\}+\tilde G^{\ov c}{}_{\ov d\un b\ov e\un c}\{-12G^{\ov e\ov d\un c\ov a\un b}+6\tilde G^{\ov d\ov a\un b\ov e\un c}-8G^{\un b\ov d\ov a\ov e\un c}-8G^{\un b\ov e\un c\ov d\ov a}+12G^{\un c\ov e\un b\ov d\ov a}\}+G_{\un b\ov d\un c}{}^{\ov c}{}_{\ov e}\{8G^{\ov d\ov e\un c\ov a\un b}+4G^{\un b\ov e\ov a\ov d\un c}-4G^{\un c\ov e\ov a\ov d\un b}+2G^{\un b\ov d\un c\ov e\ov a}-2G^{\un c\ov d\un b\ov e\ov a}\}+G_{\ov d}{}^{\ov c}{}_{\un b\ov e\un c}\{-5G^{\ov d\ov a\un b\ov e\un c}+20G^{\ov d\ov a\un c\ov e\un b}+34G^{\ov d\ov e\un b\ov a\un c}-6\tilde G^{\ov e\ov a\un c\ov d\un b}\}+G_{\ov d\un b\un c}\{-\tfrac{13}{4}G^{\ov d\ov c\un b\ov a\un c}+4G^{\un b\ov c\ov d\ov a\un c}+4G^{\un b\ov c\un c\ov d\ov a}\}+G_{\un b}{}^{\ov c}{}_{\ov d\ov e\un c}\{-22G^{\ov e\ov a\un c\ov d\un b}+2G^{\un b\ov d\ov a\ov e\un c}-2G^{\un c\ov d\ov a\ov e\un b}\}+G_{\un b}{}^{\ov c}{}_{\un c\ov d\un d}\{5G^{\un c\ov d\ov a\un d\un b}-6G^{\un b\ov d\un c\ov a\un d}+6G^{\un c\ov d\un b\ov a\un d}\}+G_{\ov d}{}^{\ov c}{}_{\ov e\ov f\un b}\{-10G^{\ov d\ov e\ov a\ov f\un b}-10G^{\ov f\ov e\ov a\ov d\un b}\}+G^{\ov c}{}_{\ov d\un b}\{-G^{\ov a\ov d\un b}+6G^{\ov d\ov a\un b}\}+G_{\un b}{}^{\ov a}{}_{\un c\ov d\ov e}\{\tfrac{1}{2}G^{\un b\ov c\un c\ov e\ov d}-\tfrac{1}{2}G^{\un c\ov c\un b\ov e\ov d}\}-3G^{\ov a}{}_{\ov d\ov e\ov f\un b}G^{\ov c\ov e\ov d\ov f\un b}-2G_{\un b\ov d\un c}{}^{\ov a}{}_{\un d}G^{\un b\ov d\un d\ov c\un c}\big)+G_{\ov c\un b\un c\un d}\big(D^{\ov c}F_{\ov d}{}^{\un a\un d}\{-8G^{\ov d\ov b\un c\ov a\un b}+4\tilde G^{\ov b\ov a\un b\ov d\un c}-4\tilde G^{\ov b\ov a\un c\ov d\un b}-2G^{\un b\ov b\ov a\ov d\un c}-2G^{\un b\ov d\un c\ov b\ov a}\}+D^{\un a}F^{\un c\ov a}{}_{\ov d}\{24\tilde G^{\ov b\ov d\un b\ov c\un d}+9G^{\un d\ov b\ov d\ov c\un b}-12G^{\un b\ov c\un d\ov b\ov d}+9G^{\un d\ov c\un b\ov b\ov d}\}+D^{\un c}F^{\un a\ov a}{}_{\ov d}\{2\tilde G^{\ov b\ov d\un d\ov c\un b}-2G^{\un d\ov b\ov d\ov c\un b}+2G^{\un b\ov c\un d\ov b\ov d}-2G^{\un d\ov c\un b\ov b\ov d}\}+D^{\ov c}F^{\un a\ov a}{}_{\ov d}\{12G^{\un b\ov d\un c\ov b\un d}+10G^{\un d\ov b\un b\ov d\un c}\}+D^{\ov c}F^{\un a\un d}{}_{\un e}\{2G^{\un b\ov b\un c\ov a\un e}+4G^{\un b\ov b\un e\ov a\un c}\}+D^{\un a}F^{\un c\ov b}{}_{\ov d}\{24G^{\ov c\ov d\un b\ov a\un d}-12\tilde G^{\ov d\ov a\un d\ov c\un b}\}+D^{\ov c}D_{\ov d}F^{\un d\ov a\ov b}\{4G^{\ov d\un b\un a\un c}-4G^{\ov d\un c\un a\un b}\}+D^{\un b}D_{\un e}F^{\un c\ov a\ov b}\{2G^{\ov c\un d\un a\un e}-G^{\ov c\un e\un a\un d}\}+D_{\un e}D^{\un b}F^{\un c\ov a\ov b}\{2G^{\ov c\un d\un a\un e}+\tfrac{1}{2}\tilde G^{\ov c\un a\un d\un e}\}+G^{\ov c\ov b}{}_{\un e}{}^{\ov a\un c}\{4D^{\un b}F^{\un a\un d\un e}-4D^{\un d}F^{\un a\un b\un e}\}+G_{\ov d}{}^{\ov b\un d\ov a\un c}\{-8D^{\un a}F^{\un b\ov c\ov d}+16D^{\un b}F^{\un a\ov c\ov d}\}+G^{\un a\un c}\{-D^{\un b}D^{\ov c}F^{\un d\ov a\ov b}+D^{\un d}D^{\ov c}F^{\un b\ov a\ov b}\}+6D^{\ov c}F^{\un a\ov b}{}_{\ov d}G^{\un d\ov d\un b\ov a\un c}-4D^{\ov c}F^{\un a\un b}{}_{\un e}G^{\un d\ov b\un e\ov a\un c}+4D^{\ov c}F_{\ov d}{}^{\un a\un b}\tilde G^{\ov b\ov a\un c\ov d\un d}+8D^{\un a}F^{\ov c\un d}{}_{\un e}G^{\un b\ov b\un e\ov a\un c}+12D^{\un b}F^{\un a\ov b}{}_{\ov d}G^{\ov c\ov a\un d\ov d\un c}+18D^{\un d}F^{\un a\ov a}{}_{\ov d}G^{\ov c\ov b\un b\ov d\un c}+6D^{\un d}F^{\un a\ov b}{}_{\ov d}G^{\ov c\ov d\un b\ov a\un c}-4D_{\ov d}F^{\ov c\un a\un d}\tilde G^{\ov b\ov a\un c\ov d\un b}-4D^{\ov c}D_{\ov d}F^{\un b\ov a\ov b}G^{\ov d\un d\un a\un c}\big)+G_{\ov c\ov d\ov e\un b}\big(D^{\ov e}F^{\ov c\un a}{}_{\un c}\{\tfrac{11}{4}G^{\un b\ov b\ov a\ov d\un c}-\tfrac{3}{2}G^{\un c\ov b\ov a\ov d\un b}+\tfrac{11}{4}G^{\un b\ov d\un c\ov b\ov a}-\tfrac{3}{2}G^{\un c\ov d\un b\ov b\ov a}\}+D^{\un a}F_{\un c}{}^{\ov c\ov d}\{\tilde G^{\ov b\ov a\un c\ov e\un b}-4G^{\un b\ov b\ov e\ov a\un c}-G^{\un c\ov b\ov a\ov e\un b}-G^{\un c\ov e\un b\ov b\ov a}\}+D^{\ov d}F^{\un a\ov b}{}_{\ov f}\{8G^{\ov c\ov f\ov a\ov e\un b}+7G^{\ov e\ov f\ov a\ov c\un b}\}+D^{\un a}F_{\un c}{}^{\ov a\ov d}\{-13G^{\un c\ov b\ov c\ov e\un b}-9G^{\un c\ov e\un b\ov b\ov c}\}+D_{\un c}F^{\un a\ov a\ov d}\{5G^{\un c\ov b\ov c\ov e\un b}+3G^{\un c\ov e\un b\ov b\ov c}\}+D_{\un c}F^{\un a\ov b\ov e}\{\tfrac{5}{2}G^{\un b\ov a\un c\ov d\ov c}-G^{\un c\ov a\un b\ov d\ov c}\}+D_{\un c}F^{\un a\ov c\ov d}\{\tfrac{1}{4}G^{\un c\ov b\ov a\ov e\un b}+\tfrac{1}{4}G^{\un c\ov e\un b\ov b\ov a}\}+D^{\ov e}D_{\ov f}F^{\un b\ov a\ov b}\{\tfrac{13}{16}G^{\ov c\ov d\ov f\un a}+7G^{\ov d\ov f\ov c\un a}\}+12D^{\ov b}F^{\un a\ov d}{}_{\ov f}G^{\ov a\ov f\ov c\ov e\un b}+4D^{\ov c}F^{\ov e\un a}{}_{\un c}G^{\ov d\ov b\un b\ov a\un c}-7D^{\ov e}F^{\ov b\un b}{}_{\un c}G^{\ov a\ov c\un a\ov d\un c}-7D^{\ov e}F^{\ov c\un b}{}_{\un c}G^{\ov d\ov b\un a\ov a\un c}-\tfrac{7}{2}D^{\ov e}F^{\un b\ov c}{}_{\ov f}G^{\ov d\ov b\ov a\ov f\un a}+\tfrac{1}{8}D^{\un a}F_{\un c}{}^{\ov a\ov b}G^{\un b\ov e\un c\ov d\ov c}+4D^{\un a}F_{\un c}{}^{\ov a\ov e}G^{\un b\ov b\un c\ov d\ov c}+\tfrac{5}{2}D^{\un a}F_{\un c}{}^{\ov b\ov e}G^{\un c\ov a\un b\ov d\ov c}+4D_{\un c}F^{\un a\ov b\ov c}\tilde G^{\ov d\ov a\un c\ov e\un b}+\tfrac{17}{2}D_{\ov f}F^{\un a\ov a\ov d}G^{\ov e\ov b\ov c\ov f\un b}+\tfrac{1}{4}D_{\ov f}F^{\un a\ov c\ov d}G^{\ov f\ov b\ov a\ov e\un b}-\tfrac{1}{2}D_{\ov f}F^{\un b\ov c\ov d}G^{\ov f\ov b\ov a\ov e\un a}+4D^{\ov a}D^{\ov e}F^{\un b\ov d}{}_{\ov f}G^{\ov c\ov f\ov b\un a}-2D^{\ov a}D^{\ov e}F_{\un c}{}^{\ov c\ov d}G^{\ov b\un a\un b\un c}-2D^{\ov a}D_{\ov f}F^{\un b\ov c\ov d}G^{\ov e\ov f\ov b\un a}-7D^{\ov e}D^{\ov b}F^{\un b\ov d}{}_{\ov f}G^{\ov c\ov f\ov a\un a}-7D^{\ov e}D^{\ov c}F^{\un b\ov a}{}_{\ov f}G^{\ov b\ov f\ov d\un a}+\tfrac{7}{16}D_{\ov f}D^{\ov e}F^{\un a\ov c\ov d}G^{\ov a\ov b\ov f\un b}\big)+G^{\ov b}{}_{\ov c\ov d\un b}\big(D^{\ov d}F_{\un c}{}^{\ov c}{}_{\ov e}\{\tfrac{13}{4}G^{\un b\ov a\un a\ov e\un c}-\tfrac{41}{4}G^{\un b\ov e\un c\ov a\un a}-3G^{\un c\ov e\un a\ov a\un b}+10G^{\un c\ov e\un b\ov a\un a}\}+D_{\un c}F^{\un a\ov a}{}_{\ov e}\{-26G^{\ov d\ov c\un b\ov e\un c}-3G^{\ov d\ov c\un c\ov e\un b}+15G^{\ov d\ov e\un b\ov c\un c}+20\tilde G^{\ov c\ov e\un c\ov d\un b}\}+D_{\un c}F^{\un a\ov d}{}_{\ov e}\{-16\tilde G^{\ov c\ov a\un b\ov e\un c}-4G^{\un c\ov c\ov a\ov e\un b}-4G^{\un c\ov e\un b\ov c\ov a}\}+D^{\un a}F_{\un c}{}^{\ov a\ov c}\{\tfrac{29}{8}G^{\ov d\un b\un c}-\tfrac{23}{8}G^{\ov d\un c\un b}\}+D^{\un a}F_{\un c}{}^{\ov c}{}_{\ov e}\{-15G^{\ov d\ov a\un b\ov e\un c}+7G^{\ov d\ov e\un b\ov a\un c}\}+D^{\un a}F_{\ov e}{}^{\un b}{}_{\un c}\{4G^{\ov d\ov c\ov a\ov e\un c}+4G^{\ov e\ov c\ov a\ov d\un c}\}+D_{\un c}F^{\un a\ov a\ov c}\{-\tfrac{45}{16}G^{\ov d\un b\un c}+\tfrac{39}{16}G^{\ov d\un c\un b}\}+D_{\un c}F^{\un a\ov c}{}_{\ov e}\{37G^{\ov d\ov a\un b\ov e\un c}-7G^{\ov d\ov e\un b\ov a\un c}\}+D_{\un c}F^{\un a\un b}{}_{\un d}\{-7G^{\ov d\ov a\un d\ov c\un c}-3G^{\ov d\ov c\un c\ov a\un d}\}+D_{\un c}F^{\un c\ov d}{}_{\ov e}\{2G^{\un a\ov c\ov a\ov e\un b}+2G^{\un a\ov e\un b\ov c\ov a}\}+D_{\ov e}F^{\ov d\un a}{}_{\un c}\{7G^{\un b\ov c\ov a\ov e\un c}-8G^{\un c\ov e\un b\ov c\ov a}\}+G_{\ov e}{}^{\ov a\un a\ov c}{}_{\un c}\{\tfrac{17}{2}D^{\ov d}F^{\ov e\un b\un c}+7D^{\ov e}F^{\ov d\un b\un c}\}+14D^{\ov d}F^{\un b}{}_{\ov e\ov f}G^{\ov f\ov c\ov a\ov e\un a}+26D^{\un a}F_{\un c}{}^{\ov a}{}_{\ov e}G^{\ov d\ov c\un b\ov e\un c}+8D^{\un a}F_{\un c}{}^{\ov d}{}_{\ov e}\tilde G^{\ov c\ov a\un b\ov e\un c}-2D_{\un c}F^{\ov d}{}_{\un d}{}^{\un c}G^{\un b\ov a\un a\ov c\un d}+12D_{\ov e}F^{\un a\ov d}{}_{\ov f}G^{\ov e\ov c\ov a\ov f\un b}+\tfrac{3}{2}D^{\ov d}D_{\un c}F^{\un b\ov a\ov c}G^{\un a\un c}\big)+F^{\un a}{}_{\un b\un c}\big(G_{\ov c\un d}{}^{\un c}\{\tilde G^{\ov b\ov a\un b\ov c\un d}-\tilde G^{\ov b\ov a\un d\ov c\un b}-G^{\un b\ov b\ov a\ov c\un d}-G^{\un b\ov c\un d\ov b\ov a}+G^{\un d\ov c\un b\ov b\ov a}\}+G_{\un d}{}^{\ov b}{}_{\un e}{}^{\ov a\un c}\{-\tfrac{3}{8}G^{\un b\un d\un e}+\tfrac{7}{8}G^{\un b\un e\un d}-\tfrac{3}{8}G^{\un d\un e\un b}+\tfrac{3}{8}G^{\un e\un d\un b}\}+\tilde G^{\ov b}{}_{\ov c}{}^{\un c}{}_{\ov d\un d}\{-12G^{\un b\ov c\ov a\ov d\un d}-12G^{\un b\ov d\un d\ov c\ov a}+20G^{\un d\ov d\un b\ov c\ov a}\}+G^{\un b}{}_{\ov c\un d}{}^{\ov b}{}_{\ov d}\{-G^{\un c\ov d\ov a\ov c\un d}-\tfrac{1}{2}G^{\un c\ov c\un d\ov d\ov a}+3G^{\un d\ov c\un c\ov d\ov a}\}+G_{\ov c}{}^{\ov b}{}_{\un d}{}^{\ov a\un c}\{\tfrac{1}{2}G^{\ov c\un b\un d}+\tfrac{21}{8}G^{\ov c\un d\un b}\}+G_{\ov c}{}^{\ov b}{}_{\un d\ov d}{}^{\un c}\{40G^{\ov c\ov a\un b\ov d\un d}+14G^{\ov c\ov a\un d\ov d\un b}\}+G^{\un b\ov b}{}_{\ov c\ov d\un d}\{-\tfrac{1}{2}G^{\un c\ov c\ov a\ov d\un d}+3G^{\un d\ov d\un c\ov c\ov a}\}+G^{\un b\ov a}{}_{\un d\ov c\ov d}\{\tfrac{1}{4}G^{\un c\ov b\un d\ov d\ov c}-\tfrac{3}{2}G^{\un d\ov b\un c\ov d\ov c}\}+G_{\un d}{}^{\ov a}{}_{\un e\ov c}{}^{\un b}\{-2G^{\un d\ov b\un e\ov c\un c}+2G^{\un e\ov b\un d\ov c\un c}\}+2G^{\ov a}{}_{\ov c}{}^{\un b}G^{\ov b\ov c\un c}+2G^{\ov b}{}_{\ov c\un d}G^{\un b\ov c\ov a\un c\un d}-2G_{\ov c}{}^{\ov b}{}_{\un d}G^{\un b\ov c\un d\ov a\un c}-12\tilde G^{\ov b}{}_{\ov c}{}^{\un b}{}_{\ov d\un d}\tilde G^{\ov c\ov a\un c\ov d\un d}-\tfrac{9}{16}G_{\ov c}{}^{\un b}{}_{\un d}G^{\un c\ov b\ov a\ov c\un d}-\tfrac{1}{4}G_{\un d}{}^{\ov b\ov a\un b}{}_{\un e}G^{\un e\un d\un c}-2G_{\un d}{}^{\ov b}{}_{\ov c\un e}{}^{\un b}G^{\un d\ov c\un e\ov a\un c}+G_{\un d}{}^{\ov a\un b}{}_{\ov c\ov d}G^{\un d\ov b\un c\ov d\ov c}-2G_{\un d\ov c}{}^{\un b\ov b}{}_{\ov d}G^{\un d\ov c\un c\ov d\ov a}\big)+F^{\un a}{}_{\ov c\ov d}\big(G_{\un b}{}^{\ov b\ov a}{}_{\ov e\un c}\{-\tilde G^{\ov d\ov c\un b\ov e\un c}+\tfrac{1}{4}G^{\un b\ov d\ov c\ov e\un c}-\tfrac{1}{4}G^{\un c\ov d\ov c\ov e\un b}+\tfrac{1}{2}G^{\un b\ov e\un c\ov d\ov c}-\tfrac{1}{2}G^{\un c\ov e\un b\ov d\ov c}\}+G_{\un b}{}^{\ov d\ov a}{}_{\ov e\un c}\{8\tilde G^{\ov b\ov c\un b\ov e\un c}-2G^{\un b\ov b\ov c\ov e\un c}+2G^{\un c\ov b\ov c\ov e\un b}-4G^{\un b\ov e\un c\ov b\ov c}+4G^{\un c\ov e\un b\ov b\ov c}\}+G_{\un b\ov e\un c}{}^{\ov b\ov a}\{-\tilde G^{\ov d\ov c\un b\ov e\un c}+\tilde G^{\ov d\ov c\un c\ov e\un b}+\tfrac{1}{4}G^{\un b\ov e\un c\ov d\ov c}-\tfrac{1}{4}G^{\un c\ov e\un b\ov d\ov c}\}+G_{\un b\ov e\un c}{}^{\ov d\ov a}\{8\tilde G^{\ov b\ov c\un b\ov e\un c}-12\tilde G^{\ov b\ov c\un c\ov e\un b}-2G^{\un b\ov e\un c\ov b\ov c}+2G^{\un c\ov e\un b\ov b\ov c}\}+G_{\ov e}{}^{\ov b\ov a}{}_{\ov f\un b}\{-\tfrac{3}{4}G^{\ov e\ov d\ov c\ov f\un b}-\tfrac{3}{4}G^{\ov f\ov d\ov c\ov e\un b}\}+G_{\ov e}{}^{\ov b\ov c}{}_{\ov f\un b}\{10G^{\ov e\ov d\ov a\ov f\un b}+10G^{\ov f\ov d\ov a\ov e\un b}\}+G_{\un b}{}^{\ov a}{}_{\un c\ov e}{}^{\ov c}\{2G^{\un b\ov b\un c\ov d\ov e}-2G^{\un c\ov b\un b\ov d\ov e}\}-12G^{\ov a}{}_{\ov e}{}^{\ov c}{}_{\ov f\un b}G^{\ov b\ov d\ov e\ov f\un b}+\tfrac{1}{2}\tilde G^{\ov b\ov a}{}_{\un b\ov e\un c}\tilde G^{\ov d\ov c\un b\ov e\un c}-6\tilde G^{\ov b\ov c}{}_{\un b\ov e\un c}\tilde G^{\ov d\ov a\un b\ov e\un c}\big)+G^{\ov a\ov b}{}_{\ov c\un b}\big(D_{\ov d}F_{\ov e}{}^{\un a}{}_{\un c}\{-6G^{\ov d\ov e\un b\ov c\un c}+3G^{\ov d\ov e\un c\ov c\un b}+\tfrac{7}{2}G^{\un b\ov e\ov c\ov d\un c}-\tfrac{3}{2}G^{\un c\ov c\ov e\ov d\un b}+2G^{\un b\ov d\un c\ov e\ov c}\}+G_{\ov d\un c}{}^{\un a}{}_{\un d}\{2D^{\un b}D^{\un c}F^{\un d\ov c\ov d}-D^{\un b}D^{\un d}F^{\un c\ov c\ov d}+2D^{\un c}D^{\un b}F^{\un d\ov c\ov d}-D^{\un c}D^{\un d}F^{\un b\ov c\ov d}-D^{\un d}D^{\un b}F^{\un c\ov c\ov d}\}+D^{\un a}F_{\un c\ov d\ov e}\{-\tfrac{45}{16}G^{\ov c\ov d\un b\ov e\un c}-\tilde G^{\ov e\ov d\un c\ov c\un b}+G^{\un c\ov e\ov d\ov c\un b}+G^{\un c\ov c\un b\ov e\ov d}\}+D_{\un c}F^{\un a}{}_{\ov d\ov e}\{\tfrac{29}{8}G^{\ov c\ov d\un b\ov e\un c}+\tilde G^{\ov e\ov d\un c\ov c\un b}-\tfrac{3}{4}G^{\un c\ov e\ov d\ov c\un b}-\tfrac{3}{4}G^{\un c\ov c\un b\ov e\ov d}\}+D_{\ov d}F^{\un a}{}_{\ov e\ov f}\{\tfrac{13}{16}G^{\ov c\ov f\ov e\ov d\un b}+\tfrac{5}{4}G^{\ov d\ov f\ov e\ov c\un b}\}+G_{\ov d}{}^{\un a}{}_{\un c}\{-\tfrac{13}{16}D^{\ov c}F^{\ov d\un b\un c}-\tfrac{1}{4}D^{\ov d}F^{\ov c\un b\un c}\}+2D^{\ov c}F_{\un c\ov d\ov e}G^{\un a\ov d\un b\ov e\un c}+\tfrac{1}{4}D_{\un c}F^{\ov c}{}_{\un d}{}^{\un c}G^{\un b\un a\un d}-\tfrac{1}{4}D_{\un c}F^{\un c}{}_{\ov d\ov e}G^{\un b\ov e\ov d\ov c\un a}+D_{\un c}F_{\ov d}{}^{\un a\un c}G^{\ov d\ov c\un b}-\tfrac{1}{2}D_{\un c}D_{\ov d}F^{\ov c\un a}{}_{\un d}\tilde G^{\ov d\un b\un c\un d}\big)+\tilde G_{\ov c\un b\un c\un d}\big(D^{\ov c}F_{\ov d}{}^{\un a\un c}\{\tfrac{11}{2}\tilde G^{\ov b\ov a\un b\ov d\un d}-\tfrac{11}{2}\tilde G^{\ov b\ov a\un d\ov d\un b}+\tfrac{1}{2}G^{\un d\ov b\ov a\ov d\un b}+\tfrac{1}{2}G^{\un d\ov d\un b\ov b\ov a}\}+D^{\un a}F^{\un b\ov a}{}_{\ov d}\{-2G^{\un c\ov b\ov d\ov c\un d}-2G^{\un c\ov c\un d\ov b\ov d}\}+D^{\un b}F^{\un a\ov a}{}_{\ov d}\{\tfrac{1}{2}G^{\un c\ov b\ov d\ov c\un d}+\tfrac{1}{2}G^{\un c\ov c\un d\ov b\ov d}\}+D^{\ov c}D_{\ov d}F^{\un c\ov a\ov b}\{\tfrac{11}{2}G^{\ov d\un b\un a\un d}-\tfrac{11}{2}G^{\ov d\un d\un a\un b}\}+G^{\ov c\ov a\un c}{}_{\ov d}{}^{\un b}\{27D^{\un a}F^{\un d\ov b\ov d}-\tfrac{27}{2}D^{\un d}F^{\un a\ov b\ov d}\}+\tfrac{3}{2}D^{\ov c}F^{\un a\ov b}{}_{\ov d}G^{\un d\ov a\un b\ov d\un c}-\tfrac{3}{2}D^{\ov c}F_{\ov d}{}^{\un a\un b}\tilde G^{\ov b\ov a\un d\ov d\un c}-\tfrac{1}{2}D^{\un d}F^{\un a\un b}{}_{\un e}G^{\ov c\ov b\un c\ov a\un e}+4D_{\ov d}F^{\ov c\un a\un c}\tilde G^{\ov b\ov a\un b\ov d\un d}+\tfrac{3}{2}D^{\ov c}D_{\ov d}F^{\un b\ov a\ov b}G^{\ov d\un c\un a\un d}-\tfrac{1}{4}D^{\un c}D^{\ov c}F^{\un d\ov a\ov b}G^{\un a\un b}\big)+G_{\ov c\un b\un c}\big(D^{\ov c}F^{\ov b\un c}{}_{\un d}\{-3G^{\ov a\un a\un b\un d}-6G^{\ov a\un d\un a\un b}-6\tilde G^{\ov a\un b\un a\un d}\}+D_{\un d}F^{\un a\ov b\ov c}\{4G^{\ov a\un b\un c\un d}+2G^{\ov a\un d\un b\un c}\}+F^{\un a}\{-\tfrac{7}{16}G^{\un b\ov b\ov a\ov c\un c}-\tfrac{9}{16}G^{\un b\ov c\un c\ov b\ov a}\}+2D^{\ov a}F^{\ov c\un c}{}_{\un d}G^{\ov b\un a\un b\un d}-2D^{\ov a}F_{\ov d}{}^{\un b\un c}G^{\ov c\ov d\ov b\un a}-2D_{\ov d}F^{\ov a\un a\un c}G^{\ov c\ov d\ov b\un b}\big)+G_{\ov c}{}^{\ov b\ov a}{}_{\ov d\un b}\big(D^{\ov c}F_{\un c}{}^{\ov d}{}_{\ov e}\{3G^{\ov e\un c\un a\un b}-6\tilde G^{\ov e\un a\un b\un c}\}+G^{\ov c}{}_{\un c}{}^{\un a}{}_{\un d}\{-\tfrac{3}{2}D^{\ov d}F^{\un b\un c\un d}+2D^{\un c}F^{\ov d\un b\un d}\}+G^{\un a}{}_{\un c}\{\tfrac{1}{2}D^{\ov c}F^{\ov d\un b\un c}+\tfrac{3}{4}D^{\ov d}F^{\ov c\un b\un c}\}+2D_{\un c}F^{\ov c\un b}{}_{\un d}G^{\ov d\un c\un a\un d}-4D_{\ov e}F^{\un b\ov d}{}_{\ov f}G^{\ov c\ov e\ov f\un a}\big)+G_{\ov c}{}^{\ov b}{}_{\un b}{}^{\ov a}{}_{\un c}\big(D^{\ov c}F_{\ov d}{}^{\un c}{}_{\un d}\{12G^{\ov d\un a\un b\un d}+12\tilde G^{\ov d\un b\un a\un d}+2\tilde G^{\ov d\un d\un a\un b}\}+D_{\ov d}F^{\ov c\un c}{}_{\un d}\{11\tilde G^{\ov d\un b\un a\un d}+6\tilde G^{\ov d\un d\un a\un b}\}+D^{\ov c}F^{\un b\un c}{}_{\un d}G^{\un a\un d}\big)+D_{\un b}F_{\un c\un d\un e}\big(G_{\ov c}{}^{\un d\un a\un e}\{G^{\un b\ov c\un c\ov b\ov a}-G^{\un c\ov c\un b\ov b\ov a}\}+G^{\un a\un d}\{G^{\un b\ov b\un c\ov a\un e}-G^{\un c\ov b\un b\ov a\un e}\}+\tfrac{1}{2}\tilde G^{\ov b\ov a\un e}{}_{\ov c}{}^{\un d}\tilde G^{\ov c\un a\un b\un c}\big)+G_{\un b\ov c\un c\ov d\un d}\big(F^{\ov b\un a\un d}\{2G^{\un b\ov a\un c\ov d\ov c}-2G^{\un c\ov a\un b\ov d\ov c}\}+D^{\ov b}F^{\un a\ov c\ov d}\{-8G^{\ov a\un c\un b\un d}-\tilde G^{\ov a\un d\un b\un c}\}\big)+G_{\un b\un c\un d}\big(D_{\un e}F^{\ov b\un a\un c}\{2G^{\ov a\un b\un d\un e}-2G^{\ov a\un e\un b\un d}\}+\tfrac{1}{2}D^{\un a}F^{\ov a\un c}{}_{\un e}\tilde G^{\ov b\un d\un b\un e}+D_{\un e}F^{\ov b\un d\un e}G^{\ov a\un a\un b\un c}\big)+D_{\ov c}F_{\un b\ov d\ov e}\big(\tfrac{11}{2}G^{\ov a\ov e\ov d\ov c}{}_{\un c}G^{\ov b\un a\un b\un c}+6G^{\ov c}{}_{\ov f}{}^{\ov a\ov d\un b}G^{\ov b\ov f\ov e\un a}-7G^{\ov e\ov b}{}_{\ov f}{}^{\ov c\un b}G^{\ov a\ov f\ov d\un a}\big)+F^{\un a}\big(\tilde G^{\ov b}{}_{\ov c\un b\ov d\un c}\{2G^{\un b\ov c\ov a\ov d\un c}+2G^{\un b\ov d\un c\ov c\ov a}\}+4\tilde G_{\ov c}{}^{\ov a}{}_{\un b\ov d\un c}G^{\un c\ov d\un b\ov b\ov c}\big)+D_{\un b}F^{\un b}{}_{\ov c\ov d}\tilde G^{\ov d\un a}{}_{\un c\un d}\{G^{\un c\ov b\ov a\ov c\un d}+G^{\un c\ov c\un d\ov b\ov a}\}+D_{\un b}F_{\ov c\un c}{}^{\un b}G_{\un d}{}^{\ov b}{}_{\un e}{}^{\ov a\un c}\{-4G^{\ov c\un a\un d\un e}+2\tilde G^{\ov c\un d\un a\un e}\}+G_{\ov c\ov d\un b\ov e\un c}\big(-11F^{\ov b\un a\un c}G^{\ov a\ov e\ov d\ov c\un b}-4D^{\ov a}F^{\ov c\un b\un c}G^{\ov d\ov e\ov b\un a}\big)-2F^{\ov a\un a}{}_{\un b}G^{\ov b}{}_{\ov c\ov d\ov e\un c}\tilde G^{\ov d\ov c\un b\ov e\un c}+\tfrac{1}{2}D_{\un b}F^{\ov a}{}_{\un c\un d}\tilde G^{\ov b}{}_{\un e}{}^{\un b\un d}G^{\un a\un c\un e}-D_{\un b}F^{\un b}{}_{\un c\un d}G^{\ov b\ov a\un d}G^{\un a\un c}\big]$\allowbreak\ 
$+G_{\ov a\ov b\ov c\un a}\big[F_{\un b}\big(D_{\un c}F^{\un b\ov c}{}_{\ov d}\{-2D^{\ov d}F^{\un c\ov a\ov b}F^{\un a}-2G^{\ov d\ov b\un a\ov a\un c}+G^{\ov d\ov b\un c\ov a\un a}-\tfrac{1}{2}\tilde G^{\ov b\ov a\un a\ov d\un c}+G^{\un a\ov b\ov a\ov d\un c}-\tfrac{1}{4}G^{\un c\ov b\ov a\ov d\un a}+G^{\un a\ov d\un c\ov b\ov a}-\tfrac{1}{4}G^{\un c\ov d\un a\ov b\ov a}\}+F_{\ov d}{}^{\un a\un b}\{\tfrac{3}{2}F^{\ov c}{}_{\un c\un d}D^{\un d}D^{\ov d}F^{\un c\ov a\ov b}+\tfrac{3}{2}F^{\ov d}{}_{\un c\un d}D^{\un d}D^{\ov c}F^{\un c\ov a\ov b}+\tfrac{3}{2}D^{\ov c}F_{\un c}{}^{\ov a\ov b}D_{\un d}F^{\ov d\un c\un d}+\tfrac{3}{2}D^{\ov d}F^{\ov c}{}_{\un c\un d}D^{\un d}F^{\un c\ov a\ov b}+\tfrac{3}{2}D^{\ov d}F_{\un c}{}^{\ov a\ov b}D_{\un d}F^{\ov c\un c\un d}-2D^{\ov d}D^{\ov c}F_{\un c}{}^{\ov a\ov b}F^{\un c}\}+D^{\un a}F_{\un c}{}^{\ov c}{}_{\ov d}\{-\tilde G^{\ov b\ov a\un b\ov d\un c}+\tfrac{1}{4}G^{\un b\ov b\ov a\ov d\un c}-G^{\un c\ov b\ov a\ov d\un b}+\tfrac{1}{4}G^{\un b\ov d\un c\ov b\ov a}-G^{\un c\ov d\un b\ov b\ov a}\}+D_{\un c}F^{\un c\ov c}{}_{\ov d}\{3G^{\ov d\ov b\un b\ov a\un a}+\tfrac{3}{2}G^{\un a\ov b\ov a\ov d\un b}-\tfrac{3}{4}G^{\un b\ov b\ov a\ov d\un a}+\tfrac{3}{2}G^{\un a\ov d\un b\ov b\ov a}-\tfrac{3}{4}G^{\un b\ov d\un a\ov b\ov a}\}+D_{\ov d}F_{\un c}{}^{\ov a\ov b}\{D^{\un b}F^{\un c\ov c\ov d}F^{\un a}-\tfrac{1}{2}G^{\un a\ov d\ov c\un b\un c}+G^{\un a\ov d\un b\ov c\un c}-G^{\un c\ov c\un a\ov d\un b}-\tfrac{1}{2}G^{\un c\ov d\un b\ov c\un a}\}+D_{\un c}F^{\un a\ov c}{}_{\ov d}\{2G^{\ov d\ov b\un b\ov a\un c}-\tilde G^{\ov b\ov a\un b\ov d\un c}+\tfrac{1}{4}G^{\un c\ov b\ov a\ov d\un b}+\tfrac{1}{4}G^{\un c\ov d\un b\ov b\ov a}\}+D_{\un c}F^{\un c\ov a}{}_{\ov d}\{3G^{\un a\ov b\ov d\ov c\un b}-\tfrac{3}{2}G^{\un b\ov b\ov d\ov c\un a}+3G^{\un a\ov c\un b\ov b\ov d}-\tfrac{3}{2}G^{\un b\ov c\un a\ov b\ov d}\}+F_{\ov d}{}^{\un a}{}_{\un c}\{-\tfrac{1}{2}F^{\ov c\un b}{}_{\un d}D^{\un c}D^{\ov d}F^{\un d\ov a\ov b}-\tfrac{1}{2}F^{\ov d\un b}{}_{\un d}D^{\un c}D^{\ov c}F^{\un d\ov a\ov b}\}+F_{\ov d\un c\un d}D^{\un d}F^{\un c\ov a\ov b}\big[-\tfrac{3}{2}D^{\un a}F^{\un b\ov c\ov d}+\tfrac{3}{4}D^{\un b}F^{\un a\ov c\ov d}\big]+D^{\ov c}F_{\un c}{}^{\ov a}{}_{\ov d}F^{\un a}\big[4D^{\un b}F^{\un c\ov b\ov d}-8D^{\un c}F^{\un b\ov b\ov d}\big]+D^{\ov c}F_{\un c}{}^{\ov b}{}_{\ov d}\{-5G^{\un a\ov a\un c\ov d\un b}-3G^{\un a\ov d\un b\ov a\un c}\}+D^{\un a}F_{\un c}{}^{\ov b}{}_{\ov d}\{-8G^{\ov c\ov d\un b\ov a\un c}-2G^{\un c\ov c\un b\ov d\ov a}\}+D^{\un b}F_{\un c}{}^{\ov c}{}_{\ov d}\{-\tfrac{1}{4}G^{\un a\ov b\ov a\ov d\un c}-\tfrac{1}{4}G^{\un a\ov d\un c\ov b\ov a}\}+D_{\un c}F^{\un a\un b}{}_{\un d}\{G^{\ov c\ov a\un c\ov b\un d}+G^{\ov c\ov b\un d\ov a\un c}\}+D_{\un c}F_{\ov d}{}^{\un a\un b}\{\tfrac{1}{2}G^{\ov c\ov b\ov a\ov d\un c}+\tfrac{1}{2}G^{\ov d\ov b\ov a\ov c\un c}\}+D_{\un c}F_{\ov d}{}^{\un a\un c}\{\tfrac{3}{2}G^{\ov c\ov b\ov a\ov d\un b}+\tfrac{3}{2}G^{\ov d\ov b\ov a\ov c\un b}\}+G^{\ov a\ov b}{}_{\ov d\un c}\{\tfrac{1}{2}D^{\un c}D^{\un a}F^{\un b\ov c\ov d}-\tfrac{1}{4}D^{\un c}D^{\un b}F^{\un a\ov c\ov d}\}-3F^{\ov c}{}_{\un c\un d}D^{\un a}F^{\un b\ov b}{}_{\ov d}D^{\un d}F^{\un c\ov a\ov d}+3D^{\ov c}F^{\un a\ov b}{}_{\ov d}G^{\ov a\ov d\un b}-\tfrac{3}{16}D^{\ov c}F_{\un c}{}^{\ov a\ov b}G^{\un c\un b\un a}-\tfrac{1}{2}D^{\un a}F_{\un c}{}^{\ov a\ov b}G^{\ov c\un b\un c}-\tfrac{1}{2}D_{\un c}F^{\ov c\un a}{}_{\un d}G^{\un b\ov b\un d\ov a\un c}-3D_{\un c}F^{\ov c}{}_{\un d}{}^{\un c}G^{\un a\ov b\un b\ov a\un d}+\tfrac{13}{16}D_{\un c}F^{\un c\ov a\ov b}G^{\ov c\un b\un a}-\tfrac{9}{16}D^{\un a}D^{\ov c}F_{\un c}{}^{\ov a\ov b}G^{\un b\un c}-\tfrac{3}{16}D_{\un c}D^{\ov c}F^{\un b\ov a\ov b}G^{\un a\un c}-\tfrac{13}{16}D_{\un c}D^{\ov c}F^{\un c\ov a\ov b}G^{\un a\un b}+D_{\un c}D^{\un a}F^{\un b\ov b}{}_{\ov d}G^{\ov a\ov d\ov c\un c}-\tfrac{3}{2}D_{\un c}D^{\un a}F_{\un d}{}^{\ov a\ov b}G^{\ov c\un b\un c\un d}+\tfrac{3}{4}D_{\un c}D^{\un c}F_{\un d}{}^{\ov a\ov b}G^{\ov c\un b\un a\un d}\big)+F_{\ov d}{}^{\un a}{}_{\un b}\big(D_{\ov e}F_{\un c}{}^{\ov a\ov b}\{-F^{\ov d\un b}{}_{\un d}D^{\un d}F^{\un c\ov c\ov e}-\tfrac{3}{2}F^{\ov e\un b}{}_{\un d}D^{\ov d}F^{\ov c\un c\un d}+\tfrac{7}{2}G^{\ov d\ov c\un b\ov e\un c}-7G^{\ov d\ov e\un b\ov c\un c}-2\tilde G^{\ov c\ov e\un c\ov d\un b}+4G^{\un c\ov c\ov e\ov d\un b}+4G^{\un b\ov d\un c\ov e\ov c}\}+F_{\ov e}{}^{\un b}{}_{\un c}\{\tfrac{3}{2}F^{\ov c\un c}{}_{\un d}D^{\ov e}D^{\ov d}F^{\un d\ov a\ov b}+\tfrac{3}{2}F^{\ov d\un c}{}_{\un d}D^{\ov e}D^{\ov c}F^{\un d\ov a\ov b}+2F^{\ov e\un c}{}_{\un d}D^{\ov d}D^{\ov c}F^{\un d\ov a\ov b}+\tfrac{3}{2}D^{\ov c}F_{\un d}{}^{\ov a\ov b}D^{\ov e}F^{\ov d\un c\un d}+\tfrac{3}{2}D^{\ov d}F_{\un d}{}^{\ov a\ov b}D^{\ov e}F^{\ov c\un c\un d}\}+D^{\ov c}F_{\un c}{}^{\ov a}{}_{\ov e}\{-4F^{\ov d\un b}{}_{\un d}D^{\un d}F^{\un c\ov b\ov e}-3G^{\ov d\ov b\un c\ov e\un b}-17G^{\ov d\ov e\un b\ov b\un c}+12G^{\un c\ov b\ov e\ov d\un b}\}+D^{\ov c}F_{\un c}{}^{\ov b}{}_{\ov e}\{-\tfrac{17}{2}G^{\ov d\ov a\un b\ov e\un c}-\tfrac{3}{2}G^{\ov d\ov e\un c\ov a\un b}-4\tilde G^{\ov e\ov a\un c\ov d\un b}+4G^{\un c\ov d\un b\ov e\ov a}\}+D^{\ov d}F_{\un c}{}^{\ov c}{}_{\ov e}\{-\tfrac{11}{4}G^{\un b\ov b\ov a\ov e\un c}+\tfrac{3}{2}G^{\un c\ov b\ov a\ov e\un b}-\tfrac{11}{4}G^{\un b\ov e\un c\ov b\ov a}+\tfrac{3}{2}G^{\un c\ov e\un b\ov b\ov a}\}+D^{\ov d}F_{\un c}{}^{\ov b}{}_{\ov e}\{-\tfrac{3}{2}G^{\ov c\ov e\un c\ov a\un b}-11G^{\un b\ov c\un c\ov e\ov a}+3G^{\un c\ov c\un b\ov e\ov a}\}+G^{\ov a\ov b}{}_{\ov e\un c}\{-\tfrac{3}{4}D^{\ov d}D^{\un b}F^{\un c\ov c\ov e}+\tfrac{3}{2}D^{\ov d}D^{\un c}F^{\un b\ov c\ov e}-2D^{\un b}D^{\ov d}F^{\un c\ov c\ov e}\}+D^{\ov d}F_{\un c}{}^{\ov a}{}_{\ov e}\{-\tfrac{3}{2}F^{\ov c\un b}{}_{\un d}D^{\un d}F^{\un c\ov b\ov e}+6G^{\un c\ov b\ov e\ov c\un b}\}+D_{\un c}F^{\un b\ov d}{}_{\ov e}\{-2G^{\ov c\ov b\ov a\ov e\un c}-2G^{\ov e\ov b\ov a\ov c\un c}\}+G^{\ov b}{}_{\ov e}{}^{\ov c}{}_{\un c}\{-3D^{\ov d}D^{\un c}F^{\un b\ov a\ov e}-4D^{\un c}D^{\ov d}F^{\un b\ov a\ov e}\}+G^{\ov b}{}_{\ov e}{}^{\ov d}{}_{\un c}\{3D^{\ov c}D^{\un c}F^{\un b\ov a\ov e}+4D^{\un c}D^{\ov c}F^{\un b\ov a\ov e}\}+G^{\ov d\ov a}{}_{\un c}{}^{\ov b}{}_{\un d}\{-3D^{\ov c}F^{\un b\un c\un d}-7D^{\un d}F^{\ov c\un b\un c}\}+\tfrac{13}{16}D^{\ov c}F_{\un c}{}^{\ov a\ov b}G^{\ov d\un b\un c}-6D^{\ov d}F^{\un b}{}_{\un c\un d}G^{\ov c\ov a\un c\ov b\un d}+\tfrac{11}{4}D^{\un b}F_{\un c}{}^{\ov c}{}_{\ov e}G^{\ov d\ov b\ov a\ov e\un c}+2D^{\un b}F_{\un c}{}^{\ov d}{}_{\ov e}G^{\ov c\ov b\ov a\ov e\un c}-2D_{\ov e}F_{\un c}{}^{\ov c\ov d}\tilde G^{\ov b\ov a\un b\ov e\un c}-2D_{\un c}D^{\ov c}F_{\un d}{}^{\ov a\ov b}G^{\ov d\un c\un b\un d}-2D_{\un c}D^{\ov d}F_{\un d}{}^{\ov a\ov b}G^{\ov c\un c\un b\un d}\big)+F_{\ov d\un b\un c}\big(D^{\ov d}F^{\un b\ov a}{}_{\ov e}\{7G^{\un a\ov b\ov e\ov c\un c}-\tfrac{3}{2}G^{\un c\ov b\ov e\ov c\un a}+7G^{\un a\ov c\un c\ov b\ov e}-\tfrac{3}{2}G^{\un c\ov c\un a\ov b\ov e}\}+D^{\ov d}F^{\un b\ov c}{}_{\ov e}\{\tfrac{7}{2}G^{\un a\ov b\ov a\ov e\un c}-\tfrac{3}{4}G^{\un c\ov b\ov a\ov e\un a}+\tfrac{7}{2}G^{\un a\ov e\un c\ov b\ov a}-\tfrac{3}{4}G^{\un c\ov e\un a\ov b\ov a}\}+D^{\ov d}F_{\ov e}{}^{\un a\un b}\{\tfrac{3}{2}G^{\ov c\ov b\ov a\ov e\un c}+\tfrac{3}{2}G^{\ov e\ov b\ov a\ov c\un c}\}+D^{\un c}F^{\ov d\un a}{}_{\un d}\{-G^{\un d\ov b\ov a\ov c\un b}-G^{\un d\ov c\un b\ov b\ov a}\}+D^{\un c}F^{\un a\ov c}{}_{\ov e}\{\tfrac{3}{4}G^{\ov d\ov b\ov a\ov e\un b}+G^{\ov e\ov b\ov a\ov d\un b}\}+D_{\un d}F^{\ov d\un a\un c}\{G^{\un d\ov b\ov a\ov c\un b}+G^{\un d\ov c\un b\ov b\ov a}\}+D_{\un d}F^{\ov d\un a\un d}\{-G^{\un c\ov b\ov a\ov c\un b}-G^{\un c\ov c\un b\ov b\ov a}\}+D_{\un d}D^{\ov c}F^{\un b\ov a\ov b}\{2G^{\ov d\un c\un a\un d}+\tfrac{1}{2}\tilde G^{\ov d\un a\un c\un d}\}-2D^{\ov a}F^{\un c\ov c\ov d}G^{\ov b\un a\un b}-7D^{\ov c}F^{\un a\ov b}{}_{\ov e}G^{\ov d\ov e\un c\ov a\un b}-3D^{\ov c}F^{\un a\un c}{}_{\un d}G^{\ov d\ov b\un d\ov a\un b}+\tfrac{1}{2}D^{\ov d}F^{\un c\ov a\ov b}G^{\ov c\un a\un b}+7D^{\ov d}F^{\un c\ov a}{}_{\ov e}G^{\ov c\ov b\un a\ov e\un b}+14D^{\ov d}F^{\un c\ov b}{}_{\ov e}G^{\ov c\ov e\un a\ov a\un b}+D^{\un c}F^{\un a\ov c\ov d}G^{\ov b\ov a\un b}+D^{\un c}F^{\un b\ov a\ov b}G^{\ov d\ov c\un a}-D_{\un d}F^{\un a\ov c\ov d}G^{\un c\ov b\un b\ov a\un d}-2D_{\un d}F^{\un d\ov c\ov d}G^{\un c\ov b\un b\ov a\un a}-D_{\ov e}F^{\ov d\un a\un c}G^{\ov e\ov b\ov a\ov c\un b}+\tfrac{3}{2}D^{\ov c}D^{\un a}F^{\un b\ov a}{}_{\ov e}G^{\ov b\ov e\ov d\un c}-2D^{\un a}D^{\ov d}F^{\un c\ov c}{}_{\ov e}G^{\ov a\ov b\ov e\un b}\big)+F^{\un a}\big(D_{\un b}F_{\un c}{}^{\ov b}{}_{\ov d}\{-\tfrac{3}{2}F^{\ov c\un b}{}_{\un d}D^{\un d}F^{\un c\ov a\ov d}-6F^{\un b\un c}{}_{\un d}D^{\ov c}F^{\un d\ov a\ov d}+4G^{\ov c\ov a\un b\ov d\un c}-7G^{\ov c\ov a\un c\ov d\un b}+\tfrac{7}{2}G^{\ov c\ov d\un c\ov a\un b}\}+D_{\un b}F_{\un c}{}^{\ov c}{}_{\ov d}\{-\tfrac{3}{2}F^{\un b\un c}{}_{\un d}D^{\ov d}F^{\un d\ov a\ov b}-2G^{\ov d\ov a\un c\ov b\un b}-4G^{\ov d\ov b\un b\ov a\un c}-\tilde G^{\ov b\ov a\un b\ov d\un c}+2\tilde G^{\ov b\ov a\un c\ov d\un b}\}+D_{\un b}F_{\un c}{}^{\ov a}{}_{\ov d}\{8G^{\ov c\ov d\un b\ov b\un c}-3G^{\un c\ov b\ov d\ov c\un b}+3G^{\un b\ov c\un c\ov b\ov d}\}+D_{\ov d}F_{\un b}{}^{\ov a\ov b}\{-\tfrac{3}{2}G^{\ov c\ov d\un b}+3G^{\ov d\ov c\un b}\}+G^{\ov a\ov b}{}_{\ov d\un b}\{-\tfrac{3}{2}D_{\un c}D^{\un b}F^{\un c\ov c\ov d}+\tfrac{3}{4}D_{\un c}D^{\un c}F^{\un b\ov c\ov d}\}+G_{\un b}{}^{\ov a}{}_{\un c}{}^{\ov b}{}_{\un d}\{3D^{\ov c}F^{\un b\un c\un d}+3D^{\un d}F^{\ov c\un b\un c}\}+9D^{\ov c}F_{\un b}{}^{\ov a}{}_{\ov d}G^{\ov d\ov b\un b}+\tfrac{9}{2}D^{\ov c}F_{\un b}{}^{\ov b}{}_{\ov d}G^{\ov a\ov d\un b}+6D_{\un b}F^{\un b}{}_{\un c\un d}G^{\ov c\ov a\un c\ov b\un d}-\tfrac{1}{2}D_{\un b}F_{\un c}{}^{\ov a\ov b}G^{\ov c\un b\un c}-\tfrac{7}{16}D_{\un b}D^{\ov c}F_{\un c}{}^{\ov a\ov b}G^{\un b\un c}+3D_{\un b}D_{\un c}F^{\un b\ov a}{}_{\ov d}G^{\ov b\ov d\ov c\un c}\big)+F^{\ov c}{}_{\un b\un c}\big(G^{\un b}{}_{\un d}\{\tfrac{1}{2}D^{\un a}D^{\un c}F^{\un d\ov a\ov b}-D^{\un a}D^{\un d}F^{\un c\ov a\ov b}-\tfrac{1}{2}D^{\un c}D^{\un a}F^{\un d\ov a\ov b}+D^{\un c}D^{\un d}F^{\un a\ov a\ov b}\}+D_{\un d}D_{\ov d}F^{\un b\ov a\ov b}\{2G^{\ov d\un c\un a\un d}-2G^{\ov d\un d\un a\un c}+\tfrac{1}{2}\tilde G^{\ov d\un a\un c\un d}\}+D^{\un c}F_{\ov d}{}^{\un a}{}_{\un d}\{4G^{\ov d\ov b\un d\ov a\un b}-2\tilde G^{\ov b\ov a\un b\ov d\un d}\}+D_{\un d}F^{\un a\un c}{}_{\un e}\{G^{\un d\ov b\un e\ov a\un b}-G^{\un e\ov b\un d\ov a\un b}\}+D_{\un d}F^{\un d\ov a\ov b}\{-\tfrac{3}{8}G^{\un c\un a\un b}-\tfrac{5}{8}G^{\un c\un b\un a}\}+\tfrac{1}{4}D^{\un a}F_{\un d}{}^{\ov a\ov b}G^{\un c\un b\un d}+4D^{\un a}F_{\un d}{}^{\ov b}{}_{\ov d}G^{\un c\ov d\un b\ov a\un d}-2D^{\un c}F_{\un d}{}^{\ov b}{}_{\ov d}G^{\un a\ov d\un d\ov a\un b}-D_{\un d}F^{\un a\un c\un d}G^{\ov b\ov a\un b}+2D_{\un d}F_{\ov d}{}^{\un a\un c}\tilde G^{\ov b\ov a\un b\ov d\un d}-D_{\ov d}F^{\un a\un c}{}_{\un d}G^{\ov d\ov b\un d\ov a\un b}\big)+F^{\ov c\un a}{}_{\un b}\big(D^{\ov a}F_{\un c\ov d\ov e}\{8G^{\ov b\ov d\un c\ov e\un b}-G^{\un b\ov e\ov d\ov b\un c}+4G^{\un c\ov e\ov d\ov b\un b}-G^{\un b\ov b\un c\ov e\ov d}+4G^{\un c\ov b\un b\ov e\ov d}\}+D_{\ov d}F_{\un c}{}^{\ov b}{}_{\ov e}\{2G^{\un b\ov e\ov a\ov d\un c}-8G^{\un c\ov e\ov a\ov d\un b}+2G^{\un b\ov d\un c\ov e\ov a}-8G^{\un c\ov d\un b\ov e\ov a}\}+D_{\un c}F_{\un d}{}^{\ov a}{}_{\ov d}\{2G^{\un b\ov d\un c\ov b\un d}-5G^{\un b\ov d\un d\ov b\un c}\}+D_{\un c}F_{\un d}{}^{\ov b}{}_{\ov d}\{-G^{\un b\ov a\un c\ov d\un d}+2G^{\un b\ov a\un d\ov d\un c}\}+G^{\ov b}{}_{\ov d\ov e\un c}\{-2D^{\un b}D^{\ov e}F^{\un c\ov a\ov d}+12D^{\un c}D^{\ov e}F^{\un b\ov a\ov d}\}+G_{\ov d\ov e}{}^{\ov a}{}_{\un c}\{D^{\un b}D^{\ov b}F^{\un c\ov d\ov e}-4D^{\un c}D^{\ov b}F^{\un b\ov d\ov e}\}+7D_{\ov d}F_{\un c}{}^{\ov a}{}_{\ov e}G^{\ov d\ov b\un c\ov e\un b}\big)+F_{\un b\un c\un d}\big(D^{\un c}F^{\un d\ov c}{}_{\ov d}\{-G^{\ov d\ov b\un b\ov a\un a}+\tfrac{1}{4}G^{\un b\ov b\ov a\ov d\un a}-\tfrac{1}{2}G^{\un a\ov d\un b\ov b\ov a}+\tfrac{1}{4}G^{\un b\ov d\un a\ov b\ov a}\}+D^{\un c}F^{\un d\ov a}{}_{\ov d}\{\tfrac{1}{2}G^{\un b\ov b\ov d\ov c\un a}-G^{\un a\ov c\un b\ov b\ov d}+\tfrac{1}{2}G^{\un b\ov c\un a\ov b\ov d}\}+D^{\un b}F^{\un a\ov a}{}_{\ov d}\{-3G^{\ov c\ov b\un d\ov d\un c}-3G^{\ov c\ov d\un c\ov b\un d}\}+D^{\un b}F^{\un a\ov c}{}_{\ov d}\{12G^{\ov d\ov b\un c\ov a\un d}-\tfrac{1}{4}G^{\un c\ov d\un d\ov b\ov a}\}-D^{\ov c}F^{\un a\ov b}{}_{\ov d}G^{\un c\ov a\un d\ov d\un b}-4D_{\ov d}F^{\un d\ov a\ov b}G^{\un b\ov c\un a\ov d\un c}+\tfrac{3}{16}D^{\un c}D^{\ov c}F^{\un d\ov a\ov b}G^{\un a\un b}+\tfrac{1}{2}D^{\un c}D^{\un a}F_{\un e}{}^{\ov a\ov b}G^{\ov c\un b\un d\un e}-\tfrac{1}{4}D^{\un c}D^{\un d}F_{\un e}{}^{\ov a\ov b}G^{\ov c\un b\un a\un e}+4D_{\ov d}D^{\ov c}F^{\un b\ov a\ov b}G^{\ov d\un c\un a\un d}\big)+G_{\ov d}{}^{\ov b\ov a}{}_{\ov e\un b}\big(3G^{\ov d\ov c\un a\ov e\un b}-6G^{\ov d\ov c\un b\ov e\un a}-6G^{\ov d\ov e\un a\ov c\un b}+3G^{\ov d\ov e\un b\ov c\un a}-7G^{\ov e\ov c\un b\ov d\un a}+\tfrac{7}{2}G^{\ov e\ov d\un b\ov c\un a}-2\tilde G^{\ov d\ov c\un a\ov e\un b}+4G^{\un a\ov d\ov c\ov e\un b}+\tfrac{7}{2}G^{\un a\ov e\ov c\ov d\un b}-\tfrac{3}{2}G^{\un b\ov c\ov e\ov d\un a}+2G^{\un a\ov d\un b\ov e\ov c}+2G^{\un a\ov e\un b\ov d\ov c}+4G^{\un b\ov d\un a\ov c\ov e}+4G^{\un b\ov e\un a\ov c\ov d}\big)+G_{\un b\ov d\un c}{}^{\ov b\ov a}\big(-\tfrac{1}{2}G^{\un a\ov d\ov c\un b\un c}+2G^{\un b\ov d\ov c\un c\un a}-\tfrac{5}{2}G^{\un a\ov c\un b\ov d\un c}+4G^{\un a\ov c\un c\ov d\un b}-3G^{\un a\ov d\un b\ov c\un c}+2G^{\un a\ov d\un c\ov c\un b}+G^{\un b\ov c\un a\ov d\un c}+2G^{\un b\ov c\un c\ov d\un a}+2G^{\un b\ov d\un a\ov c\un c}-G^{\un b\ov d\un c\ov c\un a}-\tfrac{5}{2}G^{\un c\ov c\un a\ov d\un b}-2G^{\un c\ov c\un b\ov d\un a}-3G^{\un c\ov d\un a\ov c\un b}+G^{\un c\ov d\un b\ov c\un a}\big)+G^{\ov a\ov b}{}_{\ov d\un b}\big(D_{\ov e}F_{\un c}{}^{\ov c\ov d}\{\tfrac{1}{2}D^{\ov e}F^{\un a\un b\un c}-2D^{\un b}F^{\ov e\un a\un c}+2D^{\un c}F^{\ov e\un a\un b}\}+D^{\un a}F_{\un c}{}^{\ov c}{}_{\ov e}\{3D^{\un b}F^{\un c\ov d\ov e}-\tfrac{11}{2}D^{\un c}F^{\un b\ov d\ov e}\}+D_{\un c}F^{\un a\un b}{}_{\un d}\{-\tfrac{1}{2}D^{\un c}F^{\un d\ov c\ov d}+\tfrac{1}{2}D^{\un d}F^{\un c\ov c\ov d}\}-\tfrac{1}{2}D^{\ov c}F^{\un a}{}_{\ov e\ov f}D^{\ov d}F^{\un b\ov e\ov f}-D^{\un a}F_{\un c}{}^{\ov d}{}_{\ov e}D^{\un b}F^{\un c\ov c\ov e}-\tfrac{1}{2}D^{\un b}F^{\un a\ov c}{}_{\ov e}D_{\un c}F^{\un c\ov d\ov e}+\tfrac{3}{2}D_{\un c}F^{\un a\ov c}{}_{\ov e}D^{\un c}F^{\un b\ov d\ov e}+\tfrac{1}{2}D_{\un c}F^{\un a\un b\un c}D_{\un d}F^{\un d\ov c\ov d}-\tfrac{3}{2}D_{\ov e}F^{\un a\ov c}{}_{\ov f}D^{\ov e}F^{\un b\ov d\ov f}\big)+G_{\un b}{}^{\ov b\ov a}{}_{\ov d\un c}\big(2G^{\un b\ov d\ov c\un c\un a}-\tfrac{5}{2}G^{\un a\ov c\un b\ov d\un c}-3G^{\un a\ov d\un b\ov c\un c}+2G^{\un a\ov d\un c\ov c\un b}+G^{\un b\ov c\un a\ov d\un c}+2G^{\un b\ov c\un c\ov d\un a}+2G^{\un b\ov d\un a\ov c\un c}-G^{\un b\ov d\un c\ov c\un a}-\tfrac{5}{2}G^{\un c\ov c\un a\ov d\un b}-2G^{\un c\ov c\un b\ov d\un a}-3G^{\un c\ov d\un a\ov c\un b}+G^{\un c\ov d\un b\ov c\un a}\big)+D_{\ov d}F_{\un b}{}^{\ov a\ov b}\big(D_{\ov e}F_{\un c}{}^{\ov c\ov d}\{-4G^{\ov e\un b\un a\un c}+4G^{\ov e\un c\un a\un b}-\tfrac{11}{2}\tilde G^{\ov e\un a\un b\un c}+\tfrac{3}{2}\tilde G^{\ov e\un c\un a\un b}\}+G^{\un b}{}_{\un c}\{-\tfrac{1}{4}D^{\ov d}F^{\ov c\un a\un c}+D^{\un c}F^{\un a\ov c\ov d}\}+D^{\ov c}F^{\un b}{}_{\ov e\ov f}G^{\ov e\ov f\ov d\un a}-\tfrac{1}{2}D^{\ov d}F^{\un b}{}_{\ov e\ov f}G^{\ov e\ov f\ov c\un a}+3D^{\ov d}F_{\un c}{}^{\ov c}{}_{\ov e}G^{\ov e\un c\un a\un b}+D^{\un b}F_{\un c}{}^{\ov c\ov d}G^{\un a\un c}-\tfrac{1}{2}D_{\un c}F^{\ov c\un b}{}_{\un d}\tilde G^{\ov d\un a\un c\un d}\big)+F^{\ov a}{}_{\un b\un c}\big(G^{\un b}{}_{\un d}\{-\tfrac{3}{4}D^{\ov c}D^{\un a}F^{\ov b\un c\un d}+\tfrac{3}{2}D^{\ov c}D^{\un c}F^{\ov b\un a\un d}+2D^{\un c}D^{\ov c}F^{\ov b\un a\un d}\}+G^{\ov c}{}_{\un d}{}^{\un b}\{-\tfrac{11}{4}D^{\un a}F^{\ov b\un c\un d}+\tfrac{7}{2}D^{\un c}F^{\ov b\un a\un d}\}+\tfrac{7}{2}D^{\ov c}F^{\ov b\un a}{}_{\un d}G^{\un c\un d\un b}-\tfrac{11}{4}D^{\ov c}F^{\ov b\un c}{}_{\un d}G^{\un a\un d\un b}+2D^{\un c}F^{\ov c\un a}{}_{\un d}G^{\ov b\un d\un b}+2D^{\un a}D^{\ov c}F^{\un b}{}_{\ov d\ov e}G^{\ov d\ov e\ov b\un c}\big)+G^{\ov b}{}_{\ov d\ov e\un b}\big(D^{\ov c}F_{\un c}{}^{\ov a\ov d}\{-\tfrac{19}{2}D^{\un a}F^{\ov e\un b\un c}+15D^{\un b}F^{\ov e\un a\un c}-4D^{\un c}F^{\ov e\un a\un b}\}+D^{\un a}F_{\un c}{}^{\ov a\ov d}\{-\tfrac{11}{2}D^{\ov c}F^{\ov e\un b\un c}-5D^{\un c}F^{\un b\ov c\ov e}\}+D^{\un b}F_{\un c}{}^{\ov a\ov d}\{7D^{\ov c}F^{\ov e\un a\un c}+8D^{\un a}F^{\un c\ov c\ov e}\}+2D^{\un b}F^{\un a\ov a\ov d}D_{\un c}F^{\un c\ov c\ov e}+12D_{\ov f}F^{\un a\ov a\ov d}D^{\ov f}F^{\un b\ov c\ov e}\big)+\tilde G^{\ov b\ov a}{}_{\un b\ov d\un c}\big(-8G^{\un a\ov d\ov c\un c\un b}+4G^{\un a\ov c\un b\ov d\un c}-8G^{\un a\ov c\un c\ov d\un b}-4G^{\un a\ov d\un c\ov c\un b}-2G^{\un b\ov c\un a\ov d\un c}+2G^{\un b\ov d\un c\ov c\un a}+4G^{\un c\ov c\un a\ov d\un b}+8G^{\un c\ov d\un a\ov c\un b}-4G^{\un c\ov d\un b\ov c\un a}\big)+D_{\un b}F_{\un c}{}^{\ov c}{}_{\ov d}\big(D^{\un a}F_{\un d}{}^{\ov a\ov b}\{-\tfrac{5}{2}G^{\ov d\un c\un b\un d}-\tfrac{1}{2}\tilde G^{\ov d\un d\un b\un c}\}+G^{\ov a\ov b}{}_{\ov e}{}^{\un a}\{-\tfrac{1}{2}D^{\un b}F^{\un c\ov d\ov e}+\tfrac{1}{2}D^{\un c}F^{\un b\ov d\ov e}\}+G^{\ov b}{}_{\ov e}{}^{\ov d\un a}\{2D^{\un b}F^{\un c\ov a\ov e}-2D^{\un c}F^{\un b\ov a\ov e}\}+D^{\un b}F_{\un d}{}^{\ov a\ov b}G^{\ov d\un c\un a\un d}\big)+D_{\ov d}F_{\un b}{}^{\ov a}{}_{\ov e}\big(D^{\ov c}F_{\un c}{}^{\ov b\ov e}\{-15G^{\ov d\un b\un a\un c}+8G^{\ov d\un c\un a\un b}-3\tilde G^{\ov d\un b\un a\un c}\}-6D^{\ov d}F^{\un b\ov c}{}_{\ov f}G^{\ov b\ov e\ov f\un a}-7D^{\ov d}F^{\un b\ov e}{}_{\ov f}G^{\ov b\ov f\ov c\un a}+2D^{\ov d}F_{\un c}{}^{\ov b\ov e}\tilde G^{\ov c\un a\un b\un c}-4D^{\un b}F^{\ov d\un a}{}_{\un c}G^{\ov b\ov e\ov c\un c}\big)+D^{\ov a}F_{\un b\ov d\ov e}\big(D^{\ov b}F_{\un c}{}^{\ov d\ov e}\{2G^{\ov c\un a\un b\un c}+\tilde G^{\ov c\un a\un b\un c}\}+G^{\ov d\ov e\ov b}{}_{\un c}\{\tfrac{3}{2}D^{\ov c}F^{\un a\un b\un c}-2D^{\un b}F^{\ov c\un a\un c}\}+14D^{\ov c}F^{\un a\ov e}{}_{\ov f}G^{\ov d\ov f\ov b\un b}-7D^{\ov c}F_{\un c}{}^{\ov d\ov e}G^{\ov b\un b\un a\un c}\big)+G^{\ov c\ov b}{}_{\un b\ov d\un c}\big(-27G^{\un a\ov d\ov a\un c\un b}-27G^{\un a\ov a\un c\ov d\un b}-\tfrac{13}{2}G^{\un a\ov d\un c\ov a\un b}+3G^{\un b\ov a\un c\ov d\un a}-\tfrac{3}{2}G^{\un b\ov d\un c\ov a\un a}+3G^{\un c\ov a\un a\ov d\un b}\big)+G^{\ov c}{}_{\ov d\un b}{}^{\ov b}{}_{\un c}\big(-27G^{\un a\ov d\ov a\un b\un c}+\tfrac{27}{2}G^{\un a\ov a\un c\ov d\un b}-5G^{\un c\ov a\un a\ov d\un b}+7G^{\un c\ov a\un b\ov d\un a}+7G^{\un c\ov d\un a\ov a\un b}-\tfrac{7}{2}G^{\un c\ov d\un b\ov a\un a}\big)+D_{\ov d}F_{\un b\ov e\ov f}\big(-2D^{\ov b}F^{\un b\ov e\ov f}G^{\ov a\ov d\ov c\un a}-\tfrac{7}{2}D^{\ov c}F^{\un a\ov a\ov d}G^{\ov e\ov f\ov b\un b}-\tfrac{7}{16}D^{\ov c}F^{\un b\ov a\ov b}G^{\ov e\ov f\ov d\un a}-\tfrac{1}{2}D^{\ov c}F^{\un b\ov e\ov f}G^{\ov a\ov b\ov d\un a}-\tfrac{3}{2}D^{\ov d}F^{\un b\ov c\ov f}G^{\ov a\ov b\ov e\un a}\big)+G^{\ov a\ov b\ov c}{}_{\un b}\big(D_{\un c}F_{\ov d}{}^{\un a}{}_{\un d}\{-\tfrac{1}{2}D^{\un c}F^{\ov d\un b\un d}+\tfrac{1}{2}D^{\un d}F^{\ov d\un b\un c}\}+\tfrac{1}{2}D^{\un a}F_{\un c\ov d\ov e}D^{\un b}F^{\un c\ov d\ov e}+\tfrac{1}{2}D_{\un c}F_{\ov d}{}^{\un a\un c}D_{\un d}F^{\ov d\un b\un d}+\tfrac{1}{2}D_{\ov d}F_{\ov e}{}^{\un a}{}_{\un c}D^{\ov d}F^{\ov e\un b\un c}\big)+G_{\ov d}{}^{\ov b}{}_{\un b}{}^{\ov a}{}_{\un c}\big(20G^{\un a\ov d\ov c\un b\un c}-8G^{\un a\ov c\un c\ov d\un b}+8G^{\un a\ov d\un b\ov c\un c}-16G^{\un b\ov d\un a\ov c\un c}-4G^{\un c\ov d\un b\ov c\un a}\big)+G^{\ov c}{}_{\un b\un c}\big(G^{\un a\ov b\ov a\un b\un c}+\tfrac{47}{16}G^{\un a\ov a\un b\ov b\un c}+\tfrac{35}{16}G^{\un a\ov a\un c\ov b\un b}+\tfrac{3}{2}G^{\un b\ov b\un a\ov a\un c}-2G^{\un c\ov b\un b\ov a\un a}\big)+G_{\un b\un c}{}^{\un a}\big(-2G^{\ov c\ov a\un c\ov b\un b}-\tfrac{3}{8}G^{\un b\ov b\ov a\ov c\un c}+\tfrac{3}{8}G^{\un c\ov b\ov a\ov c\un b}-\tfrac{3}{8}G^{\un b\ov c\un c\ov b\ov a}+\tfrac{3}{8}G^{\un c\ov c\un b\ov b\ov a}\big)+G^{\ov c}{}_{\ov d\ov e}{}^{\ov a}{}_{\un b}\big(-\tfrac{11}{4}G^{\un a\ov e\ov d\ov b\un b}+\tfrac{3}{2}G^{\un b\ov e\ov d\ov b\un a}-\tfrac{11}{4}G^{\un a\ov b\un b\ov e\ov d}+\tfrac{3}{2}G^{\un b\ov b\un a\ov e\ov d}\big)+G_{\ov d\ov e}{}^{\ov a}{}_{\un b}\big(F^{\ov b\un a}{}_{\un c}\{-\tfrac{3}{2}D^{\ov c}D^{\un b}F^{\un c\ov d\ov e}-2D^{\un b}D^{\ov c}F^{\un c\ov d\ov e}\}+\tfrac{3}{4}F^{\ov b\un b}{}_{\un c}D^{\ov c}D^{\un a}F^{\un c\ov d\ov e}+4D^{\ov b}F_{\un c}{}^{\ov d\ov e}D^{\un a}F^{\ov c\un b\un c}\big)+G^{\ov c}{}_{\ov d\un b}\big(\tfrac{1}{2}G^{\un a\ov b\ov a\ov d\un b}+\tfrac{1}{2}G^{\un b\ov b\ov a\ov d\un a}+\tfrac{1}{2}G^{\un a\ov d\un b\ov b\ov a}+\tfrac{1}{2}G^{\un b\ov d\un a\ov b\ov a}\big)+G_{\ov d}{}^{\ov c}{}_{\un b}\big(-G^{\un a\ov b\ov a\ov d\un b}+\tfrac{1}{2}G^{\un b\ov b\ov a\ov d\un a}-G^{\un a\ov d\un b\ov b\ov a}+\tfrac{1}{2}G^{\un b\ov d\un a\ov b\ov a}\big)+G^{\ov c}{}_{\ov d\un b}{}^{\ov a}{}_{\un c}\big(27G^{\un a\ov b\un b\ov d\un c}+\tfrac{41}{2}G^{\un a\ov d\un b\ov b\un c}-3G^{\un b\ov b\un a\ov d\un c}-17G^{\un b\ov d\un a\ov b\un c}\big)+G^{\un a}{}_{\un b}\big(D^{\ov c}F_{\un c}{}^{\ov a}{}_{\ov d}\{\tfrac{25}{16}D^{\un b}F^{\un c\ov b\ov d}+\tfrac{7}{8}D^{\un c}F^{\un b\ov b\ov d}\}+4D^{\ov a}F_{\ov d}{}^{\un b}{}_{\un c}D^{\ov b}F^{\un c\ov c\ov d}-\tfrac{5}{8}D_{\un c}F^{\ov c\un b\un c}D_{\un d}F^{\un d\ov a\ov b}\big)+G^{\un a}{}_{\un b\un c}\big(-\tfrac{41}{16}G^{\ov c\ov a\un b\ov b\un c}-\tfrac{29}{16}G^{\ov c\ov b\un c\ov a\un b}+\tfrac{5}{8}G^{\un b\ov b\ov a\ov c\un c}+\tfrac{7}{8}G^{\un c\ov c\un b\ov b\ov a}\big)+D^{\ov c}F_{\un b}{}^{\ov a\ov b}\big(D_{\un c}F_{\ov d}{}^{\un a}{}_{\un d}\{-2G^{\ov d\un c\un b\un d}+2G^{\ov d\un d\un b\un c}\}-\tfrac{1}{2}D_{\un c}F_{\ov d}{}^{\un b}{}_{\un d}\tilde G^{\ov d\un a\un c\un d}\big)+D_{\un b}F_{\un c}{}^{\ov a\ov b}\big(\tilde G_{\ov d}{}^{\un c\un b}{}_{\un d}\{-\tfrac{1}{2}D^{\un a}F^{\un d\ov c\ov d}+\tfrac{1}{4}D^{\un d}F^{\un a\ov c\ov d}\}-\tfrac{1}{2}D_{\ov d}F^{\ov c\un c}{}_{\un d}\tilde G^{\ov d\un a\un b\un d}\big)+G^{\ov c\ov b}{}_{\ov d\ov e\un b}\big(-3G^{\un b\ov d\ov a\ov e\un a}+\tfrac{19}{2}G^{\un a\ov e\un b\ov d\ov a}-11G^{\un b\ov e\un a\ov d\ov a}\big)+G_{\ov d\ov e}{}^{\ov a\ov c}{}_{\un b}\big(-7G^{\un a\ov b\ov e\ov d\un b}-4G^{\un a\ov d\un b\ov b\ov e}+8G^{\un b\ov d\un a\ov b\ov e}\big)+G^{\ov c\ov a}{}_{\un b\ov d\un c}\big(-\tfrac{27}{2}G^{\un a\ov b\un b\ov d\un c}+3G^{\un b\ov b\un a\ov d\un c}-3G^{\un b\ov d\un a\ov b\un c}\big)+G_{\un b\un c}\big(-2F^{\ov b\un c}{}_{\un d}D^{\un a}D^{\ov c}F^{\ov a\un b\un d}+\tfrac{35}{16}D^{\ov c}F^{\un c\ov b}{}_{\ov d}D^{\un a}F^{\un b\ov a\ov d}+\tfrac{1}{4}D^{\un a}F^{\un b\ov a\ov b}D_{\un d}F^{\ov c\un c\un d}\big)+G_{\un b}{}^{\un a}{}_{\un c}\big(-\tfrac{3}{2}G^{\ov c\ov b\un b\ov a\un c}-\tfrac{3}{8}G^{\un c\ov b\ov a\ov c\un b}-\tfrac{3}{8}G^{\un c\ov c\un b\ov b\ov a}\big)+D^{\un a}F_{\un b}{}^{\ov b}{}_{\ov d}D_{\un c}F_{\un d}{}^{\ov a\ov d}\{\tilde G^{\ov c\un b\un c\un d}+\tilde G^{\ov c\un d\un b\un c}\}+D_{\un b}F^{\un b\ov c}{}_{\ov d}\big(-2D_{\un c}F^{\un c\ov a}{}_{\ov e}G^{\ov b\ov e\ov d\un a}+\tfrac{1}{2}D_{\un c}F^{\un c\ov d}{}_{\ov e}G^{\ov a\ov b\ov e\un a}\big)+G^{\ov c\ov b\ov a}{}_{\ov d\un b}\big(-\tfrac{7}{16}G^{\ov d\un a\un b}+\tfrac{13}{16}G^{\ov d\un b\un a}\big)+G_{\ov d}{}^{\ov b\ov a\ov c}{}_{\un b}\big(G^{\ov d\un a\un b}+\tfrac{5}{8}G^{\ov d\un b\un a}\big)+G^{\ov b}{}_{\ov d\un b}\big(G^{\un b\ov d\ov a\ov c\un a}+G^{\un b\ov c\un a\ov d\ov a}\big)+G_{\ov d}{}^{\ov a}{}_{\un b}\big(G^{\un b\ov b\ov d\ov c\un a}+G^{\un b\ov c\un a\ov b\ov d}\big)+G_{\un b}{}^{\ov c}{}_{\un c\ov d}{}^{\ov a}\big(G^{\un a\ov b\ov d\un b\un c}+16G^{\un a\ov b\un c\ov d\un b}\big)-14D^{\ov c}F_{\un b}{}^{\ov a}{}_{\ov d}D_{\ov e}F_{\un c}{}^{\ov b\ov d}\tilde G^{\ov e\un a\un b\un c}-\tfrac{1}{2}D^{\ov c}F_{\un b\ov d\ov e}D_{\ov f}F^{\un a\ov a\ov b}G^{\ov d\ov e\ov f\un b}+2G^{\ov a}{}_{\ov d\ov e}{}^{\ov b}{}_{\un b}\tilde G^{\ov e\ov d\un b\ov c\un a}-\tfrac{27}{2}G^{\ov c}{}_{\ov d}{}^{\ov a}{}_{\ov e\un b}G^{\un a\ov b\ov d\ov e\un b}+3G_{\ov d}{}^{\ov b}{}_{\ov e}{}^{\ov c}{}_{\un b}G^{\un b\ov e\ov a\ov d\un a}\big]$\allowbreak\ 
$+G_{\ov a\un a\un b\un c}\big[D_{\un d}F^{\un b}{}_{\ov b\ov c}\big(F^{\un c}\{\tfrac{1}{2}F^{\un a\un d}{}_{\un e}D^{\ov a}F^{\un e\ov b\ov c}+2D^{\ov a}F^{\un d\ov b\ov c}F^{\un a}-G^{\ov a\ov b\un a\ov c\un d}-\tfrac{1}{2}\tilde G^{\ov c\ov b\un d\ov a\un a}-G^{\un a\ov c\ov b\ov a\un d}+\tfrac{1}{4}G^{\un d\ov c\ov b\ov a\un a}-G^{\un a\ov a\un d\ov c\ov b}+\tfrac{1}{4}G^{\un d\ov a\un a\ov c\ov b}\}+F^{\un c\un d}{}_{\un e}\{\tfrac{1}{2}F^{\un a\un e}{}_{\un f}D^{\ov a}F^{\un f\ov b\ov c}-\tfrac{3}{2}D^{\ov a}F^{\un e\ov b\ov c}F^{\un a}-\tfrac{1}{2}\tilde G^{\ov c\ov b\un e\ov a\un a}+\tfrac{1}{4}G^{\un e\ov c\ov b\ov a\un a}-\tfrac{1}{2}G^{\un a\ov a\un e\ov c\ov b}+\tfrac{1}{4}G^{\un e\ov a\un a\ov c\ov b}\}+F^{\un a\un c}{}_{\un e}\{-\tfrac{1}{2}F^{\un d\un e}{}_{\un f}D^{\ov a}F^{\un f\ov b\ov c}-24G^{\ov a\ov b\un e\ov c\un d}-8\tilde G^{\ov c\ov b\un d\ov a\un e}-\tfrac{3}{2}G^{\un e\ov c\ov b\ov a\un d}-\tfrac{3}{2}G^{\un e\ov a\un d\ov c\ov b}\}+F^{\un a\un d}{}_{\un e}\{\tfrac{1}{2}F^{\un c\un e}{}_{\un f}D^{\ov a}F^{\un f\ov b\ov c}+4\tilde G^{\ov c\ov b\un c\ov a\un e}+\tfrac{1}{4}G^{\un e\ov c\ov b\ov a\un c}-\tfrac{3}{2}G^{\un c\ov a\un e\ov c\ov b}+\tfrac{1}{2}G^{\un e\ov a\un c\ov c\ov b}\}+D^{\un a}F_{\un e}{}^{\ov b\ov c}\{-3G^{\ov a\un c\un d\un e}+G^{\ov a\un d\un c\un e}-\tfrac{1}{2}\tilde G^{\ov a\un e\un c\un d}\}+D^{\un d}F_{\un e}{}^{\ov b\ov c}\{-\tfrac{1}{2}G^{\ov a\un a\un c\un e}+G^{\ov a\un c\un a\un e}+\tilde G^{\ov a\un e\un a\un c}\}+F^{\un a}\{-D^{\ov a}F^{\un c\ov b\ov c}F^{\un d}+4G^{\ov a\ov b\un c\ov c\un d}-\tilde G^{\ov c\ov b\un c\ov a\un d}\}+10F^{\ov a\un c}{}_{\un e}G^{\un a\ov c\un d\ov b\un e}+\tfrac{3}{2}F^{\un a\un c\un d}D^{\ov a}F_{\un e}{}^{\ov b\ov c}F^{\un e}+D^{\ov a}F^{\un c\ov b\ov c}G^{\un a\un d}-D^{\ov a}F^{\un d\ov b\ov c}G^{\un a\un c}+\tfrac{1}{2}D^{\un c}F_{\un e}{}^{\ov b\ov c}G^{\ov a\un a\un d\un e}+\tfrac{1}{4}F^{\un d}G^{\un a\ov a\un c\ov c\ov b}\big)+F_{\un d}\big(D^{\un c}F^{\un b}{}_{\ov b\ov c}\{\tfrac{3}{2}F^{\un a\un d}{}_{\un e}D^{\ov a}F^{\un e\ov b\ov c}+6G^{\ov a\ov b\un d\ov c\un a}-\tfrac{3}{2}\tilde G^{\ov c\ov b\un d\ov a\un a}-\tfrac{3}{2}G^{\un a\ov c\ov b\ov a\un d}+\tfrac{3}{4}G^{\un d\ov c\ov b\ov a\un a}-\tfrac{3}{2}G^{\un a\ov a\un d\ov c\ov b}+\tfrac{3}{4}G^{\un d\ov a\un a\ov c\ov b}\}+D^{\un a}F^{\un b}{}_{\ov b\ov c}\{-2D^{\ov a}F^{\un d\ov b\ov c}F^{\un c}-4G^{\ov a\ov b\un d\ov c\un c}-\tfrac{1}{4}G^{\un d\ov c\ov b\ov a\un c}+G^{\un c\ov a\un d\ov c\ov b}-\tfrac{1}{4}G^{\un d\ov a\un c\ov c\ov b}\}+G^{\un b}{}_{\un e}\{-\tfrac{1}{2}D^{\un a}D^{\un c}F^{\ov a\un d\un e}+\tfrac{1}{4}D^{\un a}D^{\un d}F^{\ov a\un c\un e}+\tfrac{1}{2}D^{\un c}D^{\un a}F^{\ov a\un d\un e}-\tfrac{1}{4}D^{\un c}D^{\un d}F^{\ov a\un a\un e}\}+G^{\ov a}{}_{\un e}{}^{\un b}\{-\tfrac{1}{2}D^{\un a}F^{\un c\un d\un e}+\tfrac{1}{2}D^{\un c}F^{\un a\un d\un e}+\tfrac{1}{2}D^{\un e}F^{\un a\un c\un d}\}+D^{\ov a}F^{\un a}{}_{\ov b\ov c}\{3G^{\un c\ov b\un b\ov c\un d}+G^{\un c\ov c\un d\ov b\un b}\}+D^{\ov a}F^{\un c}{}_{\ov b\ov c}\{-4G^{\un a\ov b\un b\ov c\un d}+2G^{\un a\ov b\un d\ov c\un b}\}+G_{\ov b}{}^{\un d\un b}\{-2D^{\un a}F^{\un c\ov a\ov b}+D^{\un c}F^{\un a\ov a\ov b}\}+G^{\un d}{}_{\un e}{}^{\un b}\{\tfrac{1}{4}D^{\un a}F^{\ov a\un c\un e}-\tfrac{1}{4}D^{\un c}F^{\ov a\un a\un e}\}+\tfrac{1}{2}D^{\un a}F^{\un d\ov a}{}_{\ov b}G^{\ov b\un c\un b}-4D^{\un c}F^{\un a}{}_{\ov b\ov c}G^{\ov a\ov b\un d\ov c\un b}-\tfrac{1}{4}D^{\un d}F^{\ov a\un a}{}_{\un e}G^{\un c\un e\un b}+\tfrac{1}{4}D^{\un d}F^{\ov a\un c}{}_{\un e}G^{\un a\un e\un b}+\tfrac{3}{2}D_{\un e}F^{\un a\un c\un e}G^{\ov a\un d\un b}\big)+G^{\un b}{}_{\un d}\big(F_{\ov b}{}^{\un c}{}_{\un e}\{\tfrac{3}{2}D^{\ov b}D^{\un a}F^{\ov a\un d\un e}+\tfrac{3}{4}D^{\ov b}D^{\un e}F^{\ov a\un a\un d}+2D^{\un a}D^{\ov b}F^{\ov a\un d\un e}+2D^{\un e}D^{\ov b}F^{\ov a\un a\un d}\}+F^{\un a}{}_{\un e\un f}\{-\tfrac{1}{2}D^{\un e}D^{\un c}F^{\ov a\un d\un f}-\tfrac{1}{4}D^{\un e}D^{\un f}F^{\ov a\un c\un d}\}+D^{\ov a}F^{\un c}{}_{\ov b\ov c}\{D^{\un a}F^{\un d\ov b\ov c}-2D^{\un d}F^{\un a\ov b\ov c}\}+D_{\un e}F_{\ov b}{}^{\un d\un e}\{D^{\un a}F^{\un c\ov a\ov b}-\tfrac{1}{2}D^{\un c}F^{\un a\ov a\ov b}\}+D_{\ov b}F^{\ov a\un d}{}_{\un e}\{-D^{\ov b}F^{\un a\un c\un e}-2D^{\un a}F^{\ov b\un c\un e}\}+F^{\un a}\{\tfrac{3}{2}D_{\un e}D^{\un c}F^{\ov a\un d\un e}+\tfrac{3}{4}D_{\un e}D^{\un e}F^{\ov a\un c\un d}\}+F^{\un c}\{-\tfrac{3}{2}D_{\un e}D^{\un a}F^{\ov a\un d\un e}-\tfrac{3}{4}D_{\un e}D^{\un e}F^{\ov a\un a\un d}\}-F_{\ov b}{}^{\un d}{}_{\un e}D^{\un c}D^{\un a}F^{\un e\ov a\ov b}+D^{\ov a}F^{\un a}{}_{\ov b\ov c}D^{\un d}F^{\un c\ov b\ov c}-D_{\un e}F^{\ov a\un d\un e}D_{\un f}F^{\un a\un c\un f}+3D_{\ov b}F^{\un a\ov a}{}_{\ov c}D^{\ov b}F^{\ov c\un c\un d}\big)+G_{\ov b\un d}{}^{\un b}\big(F^{\ov b\un c}{}_{\un e}\{\tfrac{7}{2}D^{\un a}F^{\ov a\un d\un e}+\tfrac{11}{4}D^{\un e}F^{\ov a\un a\un d}\}+F^{\un a}\{D^{\un c}F^{\un d\ov a\ov b}-2D^{\un d}F^{\un c\ov a\ov b}\}+F^{\un c}\{D^{\un a}F^{\un d\ov a\ov b}+D^{\un d}F^{\un a\ov a\ov b}\}+4F^{\un a\un c}{}_{\un e}D^{\un e}F^{\un d\ov a\ov b}-4F^{\un c\un d}{}_{\un e}D^{\un e}F^{\un a\ov a\ov b}+8G^{\un a\ov b\ov a\un d\un c}-8G^{\un d\ov a\ov b\un a\un c}+8G^{\un a\ov a\un d\ov b\un c}+4G^{\un a\ov b\un d\ov a\un c}+2G^{\un c\ov a\un a\ov b\un d}-2G^{\un c\ov b\un d\ov a\un a}-4G^{\un d\ov a\un a\ov b\un c}-8G^{\un d\ov b\un a\ov a\un c}\big)+D_{\ov b}F^{\un b}{}_{\ov c\ov d}\big(D^{\ov a}F_{\un d}{}^{\ov c\ov d}\{4G^{\ov b\un a\un c\un d}-4G^{\ov b\un c\un a\un d}-\tfrac{11}{2}\tilde G^{\ov b\un a\un c\un d}-\tfrac{3}{2}\tilde G^{\ov b\un c\un a\un d}-\tfrac{19}{2}\tilde G^{\ov b\un d\un a\un c}\}+F^{\ov b\un c}{}_{\un d}\{-\tfrac{7}{2}G^{\un a\ov d\ov c\ov a\un d}+\tfrac{3}{4}G^{\un d\ov d\ov c\ov a\un a}-\tfrac{7}{2}G^{\un a\ov a\un d\ov d\ov c}+\tfrac{3}{4}G^{\un d\ov a\un a\ov d\ov c}\}+D^{\ov b}F_{\un d}{}^{\ov c\ov d}\{\tfrac{5}{2}G^{\ov a\un a\un c\un d}-5G^{\ov a\un c\un a\un d}-5\tilde G^{\ov a\un d\un a\un c}\}+F^{\ov a\un a}{}_{\un d}\{2G^{\un c\ov d\ov c\ov b\un d}+2G^{\un c\ov b\un d\ov d\ov c}\}\big)+G^{\un a}{}_{\ov b}{}^{\un b}{}_{\ov c\un d}\big(-2F^{\ov a\un c}{}_{\un e}D^{\un e}F^{\un d\ov b\ov c}-8F^{\ov a\un d}{}_{\un e}D^{\un e}F^{\un c\ov b\ov c}+D^{\ov a}F^{\un d\ov b\ov c}F^{\un c}+12G^{\ov a\ov b\un c\ov c\un d}-24G^{\ov a\ov b\un d\ov c\un c}-12G^{\ov a\ov c\un c\ov b\un d}+12G^{\ov a\ov c\un d\ov b\un c}+8\tilde G^{\ov c\ov b\un d\ov a\un c}+6G^{\un c\ov b\ov c\ov a\un d}+12G^{\un d\ov b\ov c\ov a\un c}-5G^{\un c\ov a\un d\ov b\ov c}-8G^{\un d\ov a\un c\ov c\ov b}\big)+G^{\ov a}{}_{\un d}{}^{\un b}\big(F_{\ov b}{}^{\un c}{}_{\un e}\{\tfrac{3}{2}D^{\ov b}F^{\un a\un d\un e}+2D^{\un a}F^{\ov b\un d\un e}\}-\tfrac{1}{2}F^{\un a}{}_{\un e\un f}D^{\un e}F^{\un c\un d\un f}-\tfrac{1}{2}F^{\un d}{}_{\un e\un f}D^{\un e}F^{\un a\un c\un f}-\tfrac{3}{2}D_{\un e}F^{\un a\un d\un e}F^{\un c}+\tfrac{3}{2}D_{\un e}F^{\un c\un d\un e}F^{\un a}+G^{\un a\un d\un c}+G^{\un c\un a\un d}-G^{\un c\un d\un a}-G^{\un d\un a\un c}+G^{\un d\un c\un a}\big)+F_{\ov b}{}^{\un b}{}_{\un d}\big(G^{\ov a}{}_{\un e}{}^{\un d}\{2D^{\un a}F^{\ov b\un c\un e}-2D^{\un c}F^{\ov b\un a\un e}\}+G^{\ov b}{}_{\un e}{}^{\un d}\{2D^{\un a}F^{\ov a\un c\un e}-2D^{\un c}F^{\ov a\un a\un e}\}+G^{\un d}{}_{\un e}\{2D^{\un a}D^{\ov a}F^{\ov b\un c\un e}-2D^{\un c}D^{\ov a}F^{\ov b\un a\un e}\}-2D^{\ov a}F^{\ov b\un a}{}_{\un e}G^{\un c\un e\un d}+2D^{\ov a}F^{\ov b\un c}{}_{\un e}G^{\un a\un e\un d}\big)+F^{\un a}\big(G^{\ov a}{}_{\ov b\un d\ov c}{}^{\un b}\{2D^{\un c}F^{\un d\ov b\ov c}+4D^{\un d}F^{\un c\ov b\ov c}\}+G_{\un d\un e}{}^{\un b}\{-\tfrac{3}{2}D^{\un c}F^{\ov a\un d\un e}+\tfrac{3}{2}D^{\un d}F^{\ov a\un c\un e}\}-3D^{\ov a}F_{\un d\ov b\ov c}G^{\un c\ov c\un b\ov b\un d}+\tfrac{3}{2}D_{\un d}F^{\ov a}{}_{\un e}{}^{\un d}G^{\un c\un e\un b}+\tfrac{3}{2}D_{\un d}F^{\un d\ov a}{}_{\ov b}G^{\ov b\un c\un b}-6D_{\un d}F^{\un d}{}_{\ov b\ov c}G^{\ov a\ov b\un c\ov c\un b}\big)+F^{\un c}\big(D^{\ov a}F_{\un d\ov b\ov c}\{4G^{\un d\ov b\un a\ov c\un b}-2G^{\un d\ov b\un b\ov c\un a}\}+D_{\un d}F^{\ov a}{}_{\un e}{}^{\un d}\{\tfrac{3}{2}G^{\un a\un b\un e}-\tfrac{3}{2}G^{\un a\un e\un b}\}+G_{\un d\un e}{}^{\un b}\{\tfrac{3}{2}D^{\un a}F^{\ov a\un d\un e}-\tfrac{3}{2}D^{\un d}F^{\ov a\un a\un e}\}-3D^{\ov a}F^{\un a}{}_{\ov b\ov c}G^{\ov b\ov c\un b}+2D^{\un a}F_{\un d\ov b\ov c}G^{\ov a\ov b\un d\ov c\un b}\big)+F^{\ov a}{}_{\un d\un e}\big(G_{\un f}{}^{\un b\un d}\{D^{\un c}F^{\un a\un e\un f}+D^{\un f}F^{\un a\un c\un e}\}+6D^{\un c}F^{\un a}{}_{\ov b\ov c}G^{\un e\ov c\un b\ov b\un d}-2D^{\un e}F^{\un a}{}_{\ov b\ov c}G^{\un c\ov b\un b\ov c\un d}+2D^{\un e}F^{\un d}{}_{\ov b\ov c}G^{\un c\ov b\un b\ov c\un a}+D_{\un f}F^{\un a\un e\un f}G^{\un c\un b\un d}-D_{\ov b}F^{\un a\un c\un e}G^{\ov b\un b\un d}\big)+F_{\ov b}{}^{\un c}{}_{\un d}\big(D^{\ov b}F^{\ov a\un d}{}_{\un e}\{\tfrac{7}{2}G^{\un a\un b\un e}-\tfrac{7}{2}G^{\un a\un e\un b}\}+7D^{\ov a}F^{\un a}{}_{\ov c\ov d}G^{\ov b\ov c\un d\ov d\un b}+\tfrac{11}{4}D^{\ov b}F^{\ov a\un a}{}_{\un e}G^{\un d\un e\un b}-4D^{\un a}F^{\un b}{}_{\ov c\ov d}G^{\ov a\ov d\ov c\ov b\un d}-\tfrac{5}{2}D^{\un a}F_{\un e}{}^{\ov a\ov b}G^{\un e\un b\un d}\big)+D_{\un d}F_{\un e\ov b\ov c}\big(D^{\un c}F^{\un b\ov b\ov c}\{\tfrac{1}{2}G^{\ov a\un a\un d\un e}-G^{\ov a\un d\un a\un e}-\tilde G^{\ov a\un e\un a\un d}\}-2F^{\ov a\un a\un d}G^{\un c\ov c\un e\ov b\un b}+2F^{\un a\un d\un e}G^{\ov a\ov b\un c\ov c\un b}-3D^{\un a}F^{\un b\ov b\ov c}G^{\ov a\un d\un c\un e}\big)+F^{\un a\un c}{}_{\un d}\big(D^{\ov a}F_{\un e\ov b\ov c}\{12G^{\un d\ov b\un e\ov c\un b}-G^{\un d\ov c\un b\ov b\un e}\}+4D^{\ov a}F_{\ov b}{}^{\un d}{}_{\un e}G^{\ov b\un b\un e}+4D^{\un b}F_{\un e\ov b\ov c}G^{\ov a\ov b\un d\ov c\un e}-D_{\un e}F^{\ov a}{}_{\un f}{}^{\un e}G^{\un d\un b\un f}\big)+G_{\ov b\ov c\ov d}{}^{\ov a\un c}\big(-10G^{\ov b\ov c\un b\ov d\un a}-4\tilde G^{\ov d\ov c\un a\ov b\un b}+4\tilde G^{\ov d\ov c\un b\ov b\un a}+2G^{\un a\ov d\ov c\ov b\un b}+2G^{\un a\ov b\un b\ov d\ov c}\big)+G^{\ov a}{}_{\ov b\un d\ov c}{}^{\un b}\big(20G^{\un c\ov c\ov b\un d\un a}-24G^{\un d\ov c\ov b\un a\un c}-4G^{\un c\ov b\un a\ov c\un d}-20G^{\un c\ov c\un d\ov b\un a}+24G^{\un d\ov b\un c\ov c\un a}\big)+G^{\un c}{}_{\ov b}{}^{\un b}{}_{\ov c\un d}\big(-2F^{\ov a\un a\un d}D_{\un e}F^{\un e\ov b\ov c}+2G^{\un a\ov b\ov c\ov a\un d}-G^{\un d\ov c\ov b\ov a\un a}+G^{\un a\ov a\un d\ov b\ov c}-G^{\un d\ov a\un a\ov c\ov b}\big)+G^{\un c}{}_{\ov b\un d\ov c}{}^{\un b}\big(-12G^{\ov a\ov b\un a\ov c\un d}+14\tilde G^{\ov b\ov c\un d\ov a\un a}+15G^{\un d\ov c\ov b\ov a\un a}-8G^{\un a\ov a\un d\ov c\ov b}-11G^{\un d\ov a\un a\ov b\ov c}\big)+G_{\un d\ov b}{}^{\un a}{}_{\ov c}{}^{\un b}\big(24G^{\ov a\ov b\un d\ov c\un c}+24G^{\ov a\ov c\un c\ov b\un d}+24\tilde G^{\ov b\ov c\un d\ov a\un c}+6G^{\un c\ov a\un d\ov b\ov c}+4G^{\un d\ov a\un c\ov c\ov b}\big)+G_{\un d\ov b}{}^{\un b}{}_{\ov c}{}^{\un a}\big(-24G^{\ov a\ov c\un c\ov b\un d}-2G^{\un c\ov b\ov c\ov a\un d}+2G^{\un d\ov b\ov c\ov a\un c}-4G^{\un c\ov a\un d\ov b\ov c}+4G^{\un d\ov a\un c\ov b\ov c}\big)+F^{\un a}{}_{\un d\un e}\big(\tfrac{1}{2}D^{\un c}F^{\ov a\un e}{}_{\un f}G^{\un d\un f\un b}-D^{\un c}F^{\un b}{}_{\ov b\ov c}G^{\un d\ov a\un e\ov c\ov b}+\tfrac{1}{2}D^{\un d}F^{\ov a\un e}{}_{\un f}G^{\un c\un f\un b}-\tfrac{1}{2}D^{\un d}F^{\un e\ov a}{}_{\ov b}G^{\ov b\un c\un b}\big)+F_{\ov b\un d\un e}\big(G^{\un c\un b\un d}\{-\tfrac{1}{2}D^{\un a}F^{\un e\ov a\ov b}-\tfrac{1}{2}D^{\un e}F^{\un a\ov a\ov b}\}+G^{\un e\un d\un b}\{D^{\un a}F^{\un c\ov a\ov b}-\tfrac{1}{2}D^{\un c}F^{\un a\ov a\ov b}\}\big)+G^{\ov a}{}_{\ov b\ov c\ov d}{}^{\un c}\big(8G^{\ov d\ov b\un a\ov c\un b}+22G^{\ov d\ov c\un b\ov b\un a}+2G^{\un a\ov c\ov b\ov d\un b}+2G^{\un a\ov d\un b\ov c\ov b}\big)+G_{\ov b\ov c}{}^{\un b}\big(2G^{\un a\ov b\ov c\ov a\un c}+G^{\un c\ov c\ov b\ov a\un a}+2G^{\un a\ov a\un c\ov b\ov c}+G^{\un c\ov a\un a\ov c\ov b}\big)+G_{\un d\ov b}{}^{\un b}{}_{\ov c\un e}\big(F^{\ov a\un a\un e}\{-2D^{\un c}F^{\un d\ov b\ov c}+2D^{\un d}F^{\un c\ov b\ov c}\}-4F^{\ov a\un c\un e}D^{\un d}F^{\un a\ov b\ov c}+F^{\un c\un d\un e}D^{\ov a}F^{\un a\ov b\ov c}\big)+G_{\un d\ov b}{}^{\un c}{}_{\ov c}{}^{\un b}\big(-24G^{\ov a\ov b\un d\ov c\un a}+4G^{\un d\ov b\ov c\ov a\un a}+6G^{\un a\ov a\un d\ov c\ov b}+4G^{\un d\ov a\un a\ov b\ov c}\big)+G_{\ov b\ov c}{}^{\un b}{}_{\ov d\un d}\big(-10F^{\ov a\un a\un d}D^{\ov b}F^{\un c\ov c\ov d}+20F^{\ov a\un c\un d}D^{\ov b}F^{\un a\ov c\ov d}-8F^{\ov b\un a\un d}D^{\ov a}F^{\un c\ov c\ov d}\big)+G^{\ov a\un c}{}_{\un d}\big(G^{\un a\un b\un d}-G^{\un a\un d\un b}+2G^{\un d\un a\un b}\big)+G^{\un a}{}_{\ov b\un d\ov c}{}^{\un b}\big(-12\tilde G^{\ov b\ov c\un d\ov a\un c}-8G^{\un c\ov a\un d\ov b\ov c}-6G^{\un d\ov a\un c\ov c\ov b}\big)+D^{\ov a}F_{\un d\ov b\ov c}\big(D^{\un a}F^{\un b\ov b\ov c}G^{\un c\un d}-4D_{\ov d}F^{\un a\ov b\ov c}G^{\ov d\un b\un c\un d}\big)+G_{\ov b\ov c\ov d}{}^{\ov a\un a}\big(-20G^{\ov b\ov d\un b\ov c\un c}-6\tilde G^{\ov d\ov c\un b\ov b\un c}\big)+G^{\ov a\un a}{}_{\un d}\big(G^{\un c\un d\un b}-G^{\un d\un c\un b}\big)+G_{\un d\ov b}{}^{\un b}{}_{\ov c}{}^{\un c}\big(24G^{\ov a\ov c\un a\ov b\un d}-12\tilde G^{\ov c\ov b\un d\ov a\un a}\big)-2F^{\ov a\un c}{}_{\un d}D^{\un b}F_{\un e\ov b\ov c}G^{\un a\ov c\un e\ov b\un d}-\tfrac{1}{2}F^{\un c}{}_{\un d\un e}D^{\un a}F^{\un b}{}_{\ov b\ov c}G^{\un d\ov a\un e\ov c\ov b}+4F_{\ov b}{}^{\un a}{}_{\un d}D^{\ov a}F^{\un c\ov b}{}_{\ov c}G^{\ov c\un b\un d}+8G^{\ov a}{}_{\ov b\ov c\ov d}{}^{\un a}G^{\ov d\ov c\un c\ov b\un b}+4G^{\ov a}{}_{\ov b}{}^{\un c}{}_{\ov c\un d}G^{\un b\ov c\un d\ov b\un a}+G^{\ov a}{}_{\un d}{}^{\un c}G^{\un a\un b\un d}\big]$\allowbreak\ 
$+G_{\un a\un b}\big[F_{\un c}\big(D_{\un d}F^{\un b}{}_{\ov a\ov b}\{F^{\un d}\big[-\tfrac{1}{2}D^{\un a}F^{\un c\ov a\ov b}+\tfrac{1}{8}D^{\un c}F^{\un a\ov a\ov b}\big]-\tfrac{1}{8}G^{\un d\ov b\ov a\un c\un a}+\tfrac{11}{8}G^{\un a\ov a\un c\ov b\un d}-\tfrac{9}{16}G^{\un c\ov a\un a\ov b\un d}\}+D^{\un b}F_{\un d\ov a\ov b}\{\tfrac{1}{2}D^{\un a}F^{\un c\ov a\ov b}F^{\un d}+\tfrac{1}{4}G^{\un d\ov b\ov a\un c\un a}-\tfrac{3}{16}G^{\un a\ov a\un c\ov b\un d}+\tfrac{7}{8}G^{\un d\ov a\un c\ov b\un a}\}+D_{\ov a}F^{\un c}{}_{\ov b\ov c}\{-D^{\ov a}F^{\un b\ov b\ov c}F^{\un a}+\tfrac{7}{16}G^{\un a\ov c\ov b\ov a\un b}+\tfrac{7}{16}G^{\un a\ov a\un b\ov c\ov b}\}+F^{\un b}{}_{\un d\un e}D^{\un d}F^{\un e}{}_{\ov a\ov b}\big[\tfrac{3}{4}D^{\un a}F^{\un c\ov a\ov b}-\tfrac{3}{8}D^{\un c}F^{\un a\ov a\ov b}\big]+F_{\ov a}{}^{\un b}{}_{\un d}\{-\tfrac{1}{2}F_{\ov b}{}^{\un d}{}_{\un e}D^{\un e}D^{\ov b}F^{\ov a\un a\un c}-\tfrac{3}{2}D_{\un e}F_{\ov b}{}^{\un d\un e}D^{\ov b}F^{\ov a\un a\un c}\}+D^{\un c}F_{\un d\ov a\ov b}\{-\tfrac{7}{16}G^{\un b\ov a\un a\ov b\un d}-\tfrac{3}{16}G^{\un b\ov b\un d\ov a\un a}\}+D_{\un d}F^{\un a\un c}{}_{\un e}\{\tfrac{1}{4}G^{\un b\un d\un e}-\tfrac{1}{8}G^{\un d\un b\un e}\}+D_{\un d}F^{\un b\un d}{}_{\un e}\{\tfrac{3}{4}G^{\un a\un c\un e}-\tfrac{3}{8}G^{\un c\un a\un e}\}+D_{\un d}F^{\un d}{}_{\ov a\ov b}\{\tfrac{3}{2}G^{\un a\ov b\un c\ov a\un b}-\tfrac{15}{16}G^{\un c\ov b\un a\ov a\un b}\}+D_{\ov a}F^{\un a}{}_{\ov b\ov c}\{\tfrac{3}{16}G^{\un b\ov c\ov b\ov a\un c}+\tfrac{3}{16}G^{\un b\ov a\un c\ov c\ov b}\}-\tfrac{1}{8}D^{\un a}F_{\un d\ov a\ov b}G^{\un d\ov a\un b\ov b\un c}+\tfrac{5}{16}D_{\un d}F^{\un a}{}_{\ov a\ov b}G^{\un d\ov b\un c\ov a\un b}+\tfrac{7}{8}D_{\un d}F^{\un c}{}_{\ov a\ov b}G^{\un b\ov a\un a\ov b\un d}+\tfrac{3}{4}D_{\un d}F_{\ov a}{}^{\un a\un d}G^{\ov a\un c\un b}+D_{\ov a}F_{\ov b}{}^{\un a\un c}D^{\ov a}F^{\ov b\un b}{}_{\un d}F^{\un d}\big)+F_{\ov a}{}^{\un b}{}_{\un c}\big(D_{\ov b}F^{\ov a\un a}{}_{\un d}\{F_{\ov c}{}^{\un d}{}_{\un e}\big[D^{\ov b}F^{\ov c\un c\un e}+\tfrac{3}{2}D^{\ov c}F^{\ov b\un c\un e}\big]+\tfrac{1}{2}F^{\un d}{}_{\un e\un f}D^{\un e}F^{\ov b\un c\un f}+2F_{\ov c}{}^{\un c}{}_{\un e}D^{\un e}F^{\un d\ov b\ov c}-\tfrac{5}{8}G^{\ov b\un d\un c}\}+D_{\ov b}F_{\ov c}{}^{\un a}{}_{\un d}\{-3G^{\ov b\ov a\un c\ov c\un d}+6G^{\ov b\ov a\un d\ov c\un c}+2\tilde G^{\ov c\ov a\un c\ov b\un d}-4G^{\un d\ov b\un c\ov a\ov c}\}+D^{\ov a}F_{\un d\ov b\ov c}\{G^{\un c\ov c\ov b\un d\un a}-\tfrac{45}{16}G^{\un c\ov c\un d\ov b\un a}\}+D^{\un a}F_{\un d\ov b\ov c}\{G^{\un c\ov c\ov b\ov a\un d}+G^{\un c\ov a\un d\ov c\ov b}\}+D^{\un c}F_{\un d\ov b\ov c}\{\tfrac{3}{4}G^{\un d\ov c\ov b\ov a\un a}-\tfrac{3}{8}G^{\un d\ov a\un a\ov c\ov b}\}+D_{\un d}F^{\un a}{}_{\ov b\ov c}\{-\tfrac{3}{4}G^{\un c\ov c\ov b\ov a\un d}-\tfrac{3}{4}G^{\un c\ov a\un d\ov c\ov b}\}+D_{\un d}F^{\un d}{}_{\ov b\ov c}\{-G^{\un c\ov a\ov b\ov c\un a}+\tfrac{3}{8}G^{\un c\ov a\un a\ov c\ov b}\}+G^{\ov a}{}_{\un d\un e}\{D^{\un c}F^{\un a\un d\un e}-D^{\un d}F^{\un a\un c\un e}\}+\tilde G_{\ov b}{}^{\un a}{}_{\un d\un e}\{-\tfrac{1}{2}D^{\un d}D^{\un c}F^{\un e\ov a\ov b}+\tfrac{1}{4}D^{\un d}D^{\un e}F^{\un c\ov a\ov b}\}-D^{\un a}F_{\un d}{}^{\ov a}{}_{\ov b}G^{\ov b\un d\un c}+2D_{\un d}F_{\ov b}{}^{\un a\un d}G^{\ov a\ov b\un c}\big)+D_{\un c}F_{\un d\ov a\ov b}\big(F^{\un a}\{-\tfrac{13}{16}F_{\ov c}{}^{\un c\un d}D^{\ov c}F^{\un b\ov a\ov b}-\tfrac{9}{16}G^{\un b\ov a\un d\ov b\un c}-\tfrac{9}{16}G^{\un c\ov a\un b\ov b\un d}+\tfrac{9}{4}G^{\un d\ov a\un b\ov b\un c}\}+F^{\un a\un c}{}_{\un e}\{\tfrac{9}{16}G^{\un e\ov a\un b\ov b\un d}-\tfrac{3}{16}G^{\un e\ov b\un d\ov a\un b}\}+F^{\un c\un d}{}_{\un e}\{-\tfrac{1}{2}G^{\un a\ov b\un b\ov a\un e}+\tfrac{5}{16}G^{\un e\ov b\un a\ov a\un b}\}+F_{\ov c}{}^{\un c\un d}\{\tfrac{1}{4}G^{\un a\ov b\ov a\ov c\un b}+\tfrac{1}{4}G^{\un a\ov c\un b\ov b\ov a}\}+G^{\un b\un c}\{-\tfrac{1}{4}D^{\un a}F^{\un d\ov a\ov b}+\tfrac{13}{32}D^{\un d}F^{\un a\ov a\ov b}\}+\tfrac{1}{4}F^{\un a\un c\un d}F^{\un b}{}_{\un e\un f}D^{\un e}F^{\un f\ov a\ov b}+F^{\un b\un c\un d}G^{\ov a\ov b\un a}+\tfrac{1}{32}D^{\un a}F^{\un b\ov a\ov b}G^{\un c\un d}-\tfrac{11}{64}D^{\un c}F^{\un a\ov a\ov b}G^{\un b\un d}+D_{\un e}F^{\ov b\un a\un e}\tilde G^{\ov a\un b\un c\un d}-\tfrac{3}{16}D_{\ov c}F^{\un b\ov a\ov b}\tilde G^{\ov c\un d\un a\un c}+D_{\ov c}F^{\un c\ov a\ov b}\tilde G^{\ov c\un b\un a\un d}\big)+D_{\ov a}F_{\un c\ov b\ov c}\big(F^{\un a\un c}{}_{\un d}\{-\tfrac{3}{4}F^{\un b\un d}{}_{\un e}D^{\ov a}F^{\un e\ov b\ov c}-2\tilde G^{\ov c\ov b\un b\ov a\un d}+\tilde G^{\ov c\ov b\un d\ov a\un b}-\tfrac{9}{16}G^{\un d\ov c\ov b\ov a\un b}+G^{\un b\ov a\un d\ov c\ov b}-\tfrac{9}{16}G^{\un d\ov a\un b\ov c\ov b}\}+F^{\un b\un c}{}_{\un d}\{-3G^{\ov a\ov b\un d\ov c\un a}-\tfrac{23}{4}G^{\ov a\ov c\un a\ov b\un d}\}+\tilde G^{\ov a\un a\un c}{}_{\un d}\{2D^{\un b}F^{\un d\ov b\ov c}-D^{\un d}F^{\un b\ov b\ov c}\}+\tilde G^{\ov a}{}_{\un d}{}^{\un b\un c}\{\tfrac{7}{4}D^{\un a}F^{\un d\ov b\ov c}-\tfrac{3}{8}D^{\un d}F^{\un a\ov b\ov c}\}-\tfrac{15}{16}F^{\ov a\un c}{}_{\un d}G^{\un d\ov c\un a\ov b\un b}+6D^{\ov a}F^{\ov b\un b}{}_{\un d}\tilde G^{\ov c\un a\un c\un d}+\tfrac{5}{64}D^{\ov a}F^{\un a\ov b\ov c}G^{\un b\un c}+\tfrac{9}{16}F^{\un a}G^{\un c\ov c\ov b\ov a\un b}\big)+G_{\un c\ov a\un d\ov b}{}^{\un b}\big(-\tfrac{1}{2}G^{\un a\ov a\ov b\un c\un d}+2G^{\un a\ov a\un d\ov b\un c}+\tfrac{9}{4}G^{\un c\ov a\un a\ov b\un d}-\tfrac{1}{2}G^{\un c\ov a\un d\ov b\un a}+G^{\un c\ov b\un a\ov a\un d}+\tfrac{1}{2}G^{\un c\ov b\un d\ov a\un a}-3G^{\un d\ov a\un a\ov b\un c}+\tfrac{1}{2}G^{\un d\ov a\un c\ov b\un a}-\tfrac{21}{8}G^{\un d\ov b\un a\ov a\un c}-\tfrac{1}{2}G^{\un d\ov b\un c\ov a\un a}\big)+G_{\ov a\ov b\un c}\big(F^{\un a}\{-\tfrac{13}{16}D^{\un b}F^{\un c\ov a\ov b}+\tfrac{13}{8}D^{\un c}F^{\un b\ov a\ov b}\}+\tfrac{1}{2}F^{\un a\un c}{}_{\un d}D^{\un d}F^{\un b\ov a\ov b}+\tfrac{1}{2}G^{\un a\ov b\ov a\un b\un c}+\tfrac{1}{2}G^{\un a\ov a\un b\ov b\un c}-\tfrac{1}{2}G^{\un a\ov a\un c\ov b\un b}-\tfrac{1}{2}G^{\un a\ov b\un b\ov a\un c}+\tfrac{1}{4}G^{\un a\ov b\un c\ov a\un b}+\tfrac{3}{8}G^{\un c\ov a\un b\ov b\un a}\big)+G^{\un b}{}_{\ov a\un c\ov b\un d}\big(-\tfrac{7}{2}G^{\un c\ov b\ov a\un d\un a}+4G^{\un d\ov a\ov b\un c\un a}-2G^{\un a\ov a\un c\ov b\un d}+2G^{\un a\ov b\un c\ov a\un d}-G^{\un a\ov b\un d\ov a\un c}+\tfrac{3}{2}G^{\un c\ov a\un a\ov b\un d}-\tfrac{3}{2}G^{\un c\ov b\un a\ov a\un d}-\tfrac{9}{4}G^{\un c\ov b\un d\ov a\un a}+4G^{\un d\ov b\un c\ov a\un a}\big)+G_{\un c\ov a}{}^{\un b}{}_{\ov b\un d}\big(\tfrac{9}{16}F^{\un c\un d}{}_{\un e}D^{\un e}F^{\un a\ov a\ov b}-\tfrac{7}{2}G^{\un a\ov a\ov b\un c\un d}+\tfrac{9}{4}G^{\un c\ov b\ov a\un d\un a}-\tfrac{13}{8}G^{\un d\ov a\ov b\un c\un a}-\tfrac{9}{4}G^{\un a\ov b\un d\ov a\un c}-\tfrac{1}{2}G^{\un c\ov a\un a\ov b\un d}+\tfrac{1}{2}G^{\un c\ov b\un a\ov a\un d}+2G^{\un d\ov b\un a\ov a\un c}\big)+F_{\ov a\un c\un d}\big(F^{\ov a\un c}{}_{\un e}\{\tfrac{1}{8}D^{\un d}F^{\un a}{}_{\ov b\ov c}D^{\un e}F^{\un b\ov b\ov c}+\tfrac{3}{2}D_{\ov b}F_{\ov c}{}^{\un a\un d}D^{\ov b}F^{\ov c\un b\un e}\}+\tfrac{3}{2}F_{\ov b}{}^{\un c}{}_{\un e}D^{\ov a}F_{\ov c}{}^{\un b\un e}D^{\ov b}F^{\ov c\un a\un d}-\tfrac{3}{8}D^{\ov a}F^{\un b\un c}{}_{\un e}G^{\un d\un a\un e}+D^{\un d}F^{\un b\ov a}{}_{\ov b}G^{\ov b\un a\un c}+\tfrac{1}{2}D^{\un d}F^{\un b}{}_{\ov b\ov c}G^{\un a\ov c\ov b\ov a\un c}-\tfrac{1}{2}D_{\un e}F^{\ov a\un a\un e}G^{\un d\un c\un b}\big)+G_{\un c\un d}\big(D_{\un e}F^{\un a\un c}{}_{\un f}\{-\tfrac{1}{8}D^{\un e}F^{\un b\un d\un f}+\tfrac{1}{8}D^{\un f}F^{\un b\un d\un e}\}-\tfrac{1}{4}D^{\un a}F^{\un c}{}_{\ov a\ov b}D^{\un b}F^{\un d\ov a\ov b}+\tfrac{7}{32}D^{\un b}F^{\un c}{}_{\ov a\ov b}D^{\un d}F^{\un a\ov a\ov b}+\tfrac{1}{8}D_{\un e}F^{\un a\un c\un e}D_{\un f}F^{\un b\un d\un f}+\tfrac{1}{8}D_{\ov a}F^{\un a\un c}{}_{\un e}D^{\ov a}F^{\un b\un d\un e}-\tfrac{3}{16}D_{\ov a}F_{\ov b}{}^{\un a\un c}D^{\ov a}F^{\ov b\un b\un d}\big)+G_{\ov a\ov b}{}^{\un a}{}_{\ov c\un c}\big(\tfrac{3}{2}G^{\ov a\ov b\un b\ov c\un c}-\tfrac{23}{4}G^{\ov a\ov b\un c\ov c\un b}-\tfrac{3}{2}G^{\ov a\ov c\un b\ov b\un c}+3G^{\ov a\ov c\un c\ov b\un b}+\tfrac{23}{8}G^{\un c\ov b\ov c\ov a\un b}+2G^{\un b\ov a\un c\ov c\ov b}\big)+G_{\ov a\ov b\un c\ov c}{}^{\un a}\big(\tfrac{3}{2}G^{\ov a\ov b\un c\ov c\un b}-\tfrac{3}{2}G^{\ov a\ov c\un c\ov b\un b}-2\tilde G^{\ov c\ov b\un c\ov a\un b}-\tfrac{13}{8}G^{\un c\ov c\ov b\ov a\un b}+2G^{\un b\ov a\un c\ov b\ov c}\big)+\tilde G_{\ov a\ov b}{}^{\un a}{}_{\ov c\un c}\big(-2G^{\ov c\ov a\un c\ov b\un b}-2G^{\ov c\ov b\un b\ov a\un c}-\tfrac{1}{2}\tilde G^{\ov b\ov a\un b\ov c\un c}+G^{\un b\ov b\ov a\ov c\un c}+G^{\un b\ov c\un c\ov b\ov a}\big)+G^{\un a}{}_{\ov a\ov b\ov c\un c}\big(\tfrac{7}{2}G^{\ov c\ov a\un c\ov b\un b}-G^{\un b\ov b\ov a\ov c\un c}+\tfrac{3}{4}G^{\un c\ov b\ov a\ov c\un b}-G^{\un b\ov c\un c\ov b\ov a}+\tfrac{3}{4}G^{\un c\ov c\un b\ov b\ov a}\big)+G_{\un c\ov a\ov b\un d}{}^{\un b}\big(-\tfrac{1}{8}F^{\un c\un d}{}_{\un e}D^{\un e}F^{\un a\ov a\ov b}-\tfrac{1}{4}G^{\un a\ov b\ov a\un c\un d}+\tfrac{1}{4}G^{\un c\ov b\ov a\un d\un a}-\tfrac{1}{4}G^{\un d\ov b\ov a\un c\un a}-\tfrac{11}{8}G^{\un d\ov a\un c\ov b\un a}\big)+G_{\un c}{}^{\un a}{}_{\un d}\big(-\tfrac{1}{8}F^{\un c}{}_{\un e\un f}D^{\un e}F^{\un b\un d\un f}+\tfrac{19}{64}G^{\un b\un c\un d}-\tfrac{1}{8}G^{\un c\un b\un d}+\tfrac{11}{64}G^{\un d\un b\un c}-\tfrac{1}{4}G^{\un d\un c\un b}\big)+F^{\un a}{}_{\un c\un d}\big(\tfrac{3}{16}D^{\un b}F_{\un e\ov a\ov b}G^{\un c\ov a\un d\ov b\un e}+\tfrac{1}{2}D_{\un e}F^{\un b\un e}{}_{\un f}G^{\un c\un d\un f}+\tfrac{1}{2}D_{\ov a}F^{\un b\un c}{}_{\un e}G^{\ov a\un d\un e}-\tfrac{3}{16}D_{\ov a}F^{\un b}{}_{\ov b\ov c}G^{\un c\ov a\un d\ov c\ov b}\big)+G^{\un a}{}_{\ov a\un c\ov b\ov c}\big(-\tilde G^{\ov c\ov b\un c\ov a\un b}+\tfrac{3}{4}G^{\un c\ov c\ov b\ov a\un b}-\tfrac{1}{2}G^{\un b\ov a\un c\ov c\ov b}+\tfrac{3}{4}G^{\un c\ov a\un b\ov c\ov b}\big)+F^{\un b}{}_{\un c\un d}\big(D_{\un e}F^{\un a}{}_{\ov a\ov b}\{\tfrac{1}{8}G^{\un c\ov a\un d\ov b\un e}+\tfrac{21}{8}G^{\un c\ov b\un e\ov a\un d}\}-\tfrac{57}{16}D^{\un a}F_{\un e\ov a\ov b}G^{\un c\ov b\un e\ov a\un d}\big)+G_{\ov a\ov b\ov c\ov d}{}^{\un a}\big(\tfrac{7}{8}G^{\ov a\ov c\ov b\ov d\un b}-3G^{\ov a\ov c\ov d\ov b\un b}-\tfrac{9}{16}G^{\ov d\ov c\ov b\ov a\un b}\big)+G_{\un c\ov a\ov b\ov c}{}^{\un a}\big(-\tfrac{5}{8}G^{\un c\ov b\ov a\ov c\un b}+G^{\un c\ov b\ov c\ov a\un b}-\tfrac{5}{8}G^{\un c\ov c\un b\ov b\ov a}\big)+G_{\un c\ov a}{}^{\un a}{}_{\ov b\ov c}\big(\tilde G^{\ov c\ov b\un c\ov a\un b}-\tfrac{5}{16}G^{\un c\ov a\un b\ov c\ov b}+G^{\un c\ov c\un b\ov a\ov b}\big)+G^{\un b}{}_{\un c}\big(\tfrac{3}{32}D^{\un a}F^{\un c}{}_{\ov a\ov b}D_{\un d}F^{\un d\ov a\ov b}-\tfrac{1}{4}D_{\un d}F_{\ov a}{}^{\un a\un d}D_{\un e}F^{\ov a\un c\un e}-\tfrac{1}{4}D_{\ov a}F_{\ov b}{}^{\un a}{}_{\un d}D^{\ov a}F^{\ov b\un c\un d}\big)+G^{\un a}{}_{\un c\un d}\big(-\tfrac{1}{4}G^{\un b\un c\un d}-\tfrac{7}{64}G^{\un d\un b\un c}+\tfrac{29}{64}G^{\un d\un c\un b}\big)+G_{\un c\un d}{}^{\un a}\big(-\tfrac{9}{64}G^{\un b\un c\un d}-\tfrac{5}{64}G^{\un c\un d\un b}+\tfrac{5}{64}G^{\un d\un c\un b}\big)+G_{\ov a\ov b}{}^{\un a}\big(\tfrac{1}{2}G^{\ov a\ov b\un b}-\tfrac{1}{2}G^{\ov b\ov a\un b}\big)+G_{\ov a}{}^{\un b}{}_{\un c}\big(\tfrac{13}{16}D_{\un d}F^{\ov a\un c\un d}F^{\un a}+\tfrac{1}{8}G^{\ov a\un a\un c}\big)+\tfrac{11}{64}G_{\ov a\un c}{}^{\un a}G^{\ov a\un c\un b}+4G^{\un b}{}_{\ov a\ov b\un c\un d}G^{\un a\ov b\un d\ov a\un c}+G_{\un c\ov a\ov b}{}^{\un b}{}_{\un d}G^{\un c\ov b\un d\ov a\un a}\big]$\allowbreak\ 
$+F_{\un a}\big[F_{\un b}\big(G_{\ov a\ov b}{}^{\un a}{}_{\ov c\un c}\{4F^{\ov a\un c}{}_{\un d}D^{\un d}F^{\un b\ov b\ov c}+8F^{\un b\un c}{}_{\un d}D^{\ov a}F^{\un d\ov b\ov c}-4G^{\ov a\ov b\un b\ov c\un c}+12G^{\ov a\ov b\un c\ov c\un b}+4G^{\ov a\ov c\un b\ov b\un c}-6G^{\ov a\ov c\un c\ov b\un b}+2G^{\un b\ov a\un c\ov b\ov c}+4G^{\un c\ov a\un b\ov c\ov b}\}+\tilde G_{\ov a\ov b}{}^{\un a}{}_{\ov c\un c}\{2F^{\un b\un c}{}_{\un d}D^{\ov c}F^{\un d\ov a\ov b}+4G^{\ov c\ov a\un c\ov b\un b}+4G^{\ov c\ov b\un b\ov a\un c}+\tilde G^{\ov b\ov a\un b\ov c\un c}-G^{\un b\ov b\ov a\ov c\un c}-G^{\un b\ov c\un c\ov b\ov a}+2G^{\un c\ov c\un b\ov b\ov a}\}+G_{\ov a\ov b\un c\ov c}{}^{\un a}\{-2F^{\un b\un c}{}_{\un d}D^{\ov a}F^{\un d\ov b\ov c}+2G^{\ov a\ov c\un c\ov b\un b}-2G^{\un b\ov b\ov c\ov a\un c}+4G^{\un c\ov b\ov c\ov a\un b}-2G^{\un b\ov a\un c\ov b\ov c}+4G^{\un c\ov a\un b\ov b\ov c}\}+\tilde G_{\ov a\ov b\un c\ov c}{}^{\un a}\{-F^{\un b\un c}{}_{\un d}D^{\ov c}F^{\un d\ov a\ov b}-4G^{\ov c\ov b\un b\ov a\un c}+4G^{\ov c\ov b\un c\ov a\un b}+G^{\un b\ov c\un c\ov b\ov a}-2G^{\un c\ov c\un b\ov b\ov a}\}+G_{\un c\ov a}{}^{\un b}{}_{\ov b\un d}\{4G^{\un a\ov b\un d\ov a\un c}-2G^{\un c\ov b\un d\ov a\un a}-4G^{\un d\ov b\un a\ov a\un c}+4G^{\un d\ov b\un c\ov a\un a}\}+G_{\ov a}{}^{\un a}{}_{\un c}\{F_{\ov b}{}^{\un c}{}_{\un d}\big[-D^{\un b}F^{\un d\ov a\ov b}+2D^{\un d}F^{\un b\ov a\ov b}\big]-\tfrac{1}{2}G^{\ov a\un b\un c}\}+G^{\un b}{}_{\ov a\un c\ov b\un d}\{-G^{\un a\ov b\un d\ov a\un c}+G^{\un c\ov b\un d\ov a\un a}-2G^{\un d\ov b\un c\ov a\un a}\}+G_{\ov a\ov b\ov c\ov d}{}^{\un a}\{-2G^{\ov a\ov c\ov b\ov d\un b}-2G^{\ov d\ov c\ov b\ov a\un b}\}+G_{\ov a\ov b}{}^{\un b}{}_{\ov c\un c}\{2F^{\ov a\un a}{}_{\un d}D^{\un d}F^{\un c\ov b\ov c}-8G^{\un c\ov b\ov c\ov a\un a}\}+G^{\un b}{}_{\un c\un d}\{-\tfrac{1}{8}G^{\un a\un d\un c}+\tfrac{1}{2}G^{\un d\un a\un c}\}-\tfrac{1}{2}G_{\un c}{}^{\un a}{}_{\un d}G^{\un d\un b\un c}\big)+F_{\ov a\un b\un c}\big(G_{\un d\ov b}{}^{\un a}{}_{\ov c}{}^{\un b}\{-2G^{\ov a\ov b\un c\ov c\un d}+G^{\ov a\ov c\un c\ov b\un d}+\tilde G^{\ov b\ov c\un d\ov a\un c}-2G^{\un c\ov c\ov b\ov a\un d}+\tfrac{1}{2}G^{\un d\ov c\ov b\ov a\un c}-2G^{\un c\ov a\un d\ov c\ov b}+\tfrac{1}{2}G^{\un d\ov a\un c\ov c\ov b}\}+G^{\un c}{}_{\ov b}{}^{\un b}{}_{\ov c\un d}\{-\tfrac{3}{2}F^{\ov a\un a}{}_{\un e}D^{\un e}F^{\un d\ov b\ov c}+6G^{\ov a\ov b\un a\ov c\un d}-6G^{\ov a\ov c\un a\ov b\un d}+6G^{\un d\ov b\ov c\ov a\un a}-\tfrac{3}{2}G^{\un a\ov a\un d\ov b\ov c}-3G^{\un d\ov a\un a\ov c\ov b}\}+G_{\ov b\un d}{}^{\un b}\{\tfrac{1}{2}G^{\un d\ov a\ov b\un a\un c}+\tfrac{1}{2}G^{\un c\ov a\un a\ov b\un d}-2G^{\un c\ov a\un d\ov b\un a}-G^{\un d\ov a\un a\ov b\un c}\}+G^{\un c}{}_{\ov b\un d\ov c}{}^{\un b}\{\tfrac{1}{2}F^{\ov a\un a}{}_{\un e}D^{\un e}F^{\un d\ov b\ov c}+4G^{\ov a\ov c\un a\ov b\un d}+3G^{\un d\ov c\ov b\ov a\un a}+G^{\un a\ov a\un d\ov b\ov c}\}+F_{\ov b}{}^{\un b}{}_{\un d}\{-\tfrac{1}{2}D^{\ov a}F^{\ov b\un a}{}_{\un e}G^{\un c\un e\un d}-\tfrac{1}{2}D^{\un c}F^{\ov a\un a}{}_{\un e}G^{\ov b\un e\un d}-\tfrac{1}{2}D^{\un c}F^{\ov b\un a}{}_{\un e}G^{\ov a\un e\un d}\}+G^{\ov a}{}_{\ov b\ov c\ov d}{}^{\un a}\{\tfrac{3}{2}G^{\un c\ov c\ov b\ov d\un b}+\tfrac{3}{2}G^{\un c\ov d\un b\ov c\ov b}\}+G_{\ov b\ov c\ov d}{}^{\ov a\un a}\{\tfrac{3}{2}G^{\un c\ov d\ov c\ov b\un b}+\tfrac{3}{2}G^{\un c\ov b\un b\ov d\ov c}\}+G^{\ov a}{}_{\un d}{}^{\un b}\{\tfrac{3}{16}G^{\un c\un a\un d}+\tfrac{7}{16}G^{\un c\un d\un a}\}+G_{\ov b}{}^{\un a\un b}\{-3G^{\ov a\ov b\un c}+\tfrac{3}{2}G^{\ov b\ov a\un c}\}-6F^{\un a}{}_{\un d\un e}D^{\un c}F^{\un b}{}_{\ov b\ov c}G^{\ov a\ov b\un d\ov c\un e}-3G_{\ov b\ov c}{}^{\un b}\tilde G^{\ov c\ov b\un a\ov a\un c}-2G^{\ov a}{}_{\ov b\un d\ov c}{}^{\un b}G^{\un c\ov c\ov b\un a\un d}+\tfrac{3}{4}G^{\ov a\un a}{}_{\un d}G^{\un c\un b\un d}\big)+F_{\un b\un c\un d}\big(G^{\un b}{}_{\ov a}{}^{\un c}{}_{\ov b\ov c}\{-3G^{\ov a\ov b\un a\ov c\un d}-3G^{\ov a\ov c\un d\ov b\un a}+\tfrac{3}{2}\tilde G^{\ov c\ov b\un a\ov a\un d}-\tfrac{3}{2}\tilde G^{\ov c\ov b\un d\ov a\un a}\}+G_{\ov a\ov b}{}^{\un c}{}_{\ov c}{}^{\un d}\{2G^{\un b\ov b\ov c\ov a\un a}+2G^{\un b\ov a\un a\ov b\ov c}\}+G^{\un a}{}_{\ov a\un e\ov b}{}^{\un d}\{G^{\un b\ov a\un e\ov b\un c}+3G^{\un b\ov b\un c\ov a\un e}\}+G_{\un e\ov a}{}^{\un a}{}_{\ov b}{}^{\un d}\{-3G^{\un b\ov a\un e\ov b\un c}-6G^{\un b\ov b\un c\ov a\un e}\}+G^{\un a}{}_{\un e}{}^{\un c}\{-\tfrac{3}{8}G^{\un b\un d\un e}-\tfrac{1}{8}G^{\un b\un e\un d}\}+G_{\un e}{}^{\un a\un c}\{\tfrac{3}{4}G^{\un b\un d\un e}+\tfrac{1}{4}G^{\un b\un e\un d}\}+\tfrac{1}{2}\tilde G_{\ov a\ov b}{}^{\un d}{}_{\ov c}{}^{\un c}G^{\un b\ov c\un a\ov b\ov a}-\tfrac{1}{2}G^{\un b}{}_{\ov a}{}^{\un a}{}_{\ov b\un e}G^{\un c\ov b\un e\ov a\un d}\big)+D_{\un b}F_{\un c\ov a\ov b}\big(\tilde G_{\ov c}{}^{\un c\un a}{}_{\un d}\{-G^{\ov c\ov b\un d\ov a\un b}+\tfrac{1}{2}\tilde G^{\ov b\ov a\un b\ov c\un d}-\tfrac{1}{2}\tilde G^{\ov b\ov a\un d\ov c\un b}\}+G_{\ov c}{}^{\ov a\un a\ov b}{}_{\un d}\{-3\tilde G^{\ov c\un c\un b\un d}+3\tilde G^{\ov c\un d\un b\un c}\}+3G_{\ov c}{}^{\ov b\un a\ov a}{}_{\un d}\tilde G^{\ov c\un b\un c\un d}-\tfrac{3}{2}G^{\ov b\un a}{}_{\un d}\tilde G^{\ov a\un d\un b\un c}\big)+F^{\un a}{}_{\un b\un c}\big(G_{\un d\ov a}{}^{\un b}{}_{\ov b\ov c}\{-G^{\ov a\ov b\un d\ov c\un c}-G^{\ov a\ov c\un c\ov b\un d}-\tfrac{1}{2}\tilde G^{\ov c\ov b\un c\ov a\un d}+\tfrac{1}{2}\tilde G^{\ov c\ov b\un d\ov a\un c}\}+\tfrac{3}{2}G_{\ov a\ov b\un d}G^{\un c\ov b\un d\ov a\un b}+\tfrac{1}{2}G^{\un b}{}_{\ov a\un d\ov b\un e}G^{\un e\ov a\un d\ov b\un c}\big)+D_{\ov a}F_{\un b\ov b\ov c}\big(\tilde G^{\ov a}{}_{\un c}{}^{\un a}{}_{\un d}\{-G^{\un b\ov c\un c\ov b\un d}+G^{\un b\ov c\un d\ov b\un c}\}+\tilde G^{\ov a}{}_{\un c}{}^{\un b}{}_{\un d}\{-G^{\un d\ov b\un a\ov c\un c}+3G^{\un d\ov b\un c\ov c\un a}\}+\tilde G^{\ov a\un a}{}_{\un c\un d}G^{\un b\ov b\un c\ov c\un d}\big)+F_{\ov a}{}^{\un a}{}_{\un b}\big(G^{\ov a}{}_{\ov b\ov c\ov d\un c}\{-\tfrac{1}{2}G^{\un c\ov c\ov b\ov d\un b}-\tfrac{1}{2}G^{\un c\ov d\un b\ov c\ov b}\}+G_{\ov b\ov c\ov d}{}^{\ov a}{}_{\un c}\{-\tfrac{1}{2}G^{\un c\ov d\ov c\ov b\un b}-\tfrac{1}{2}G^{\un c\ov b\un b\ov d\ov c}\}\big)+D_{\un b}F^{\un b}{}_{\ov a\ov b}\big(-3G_{\ov c}{}^{\ov a}{}_{\un c}{}^{\ov b}{}_{\un d}\tilde G^{\ov c\un d\un a\un c}+\tfrac{3}{2}G^{\ov b}{}_{\un c\un d}\tilde G^{\ov a\un d\un a\un c}\big)-\tfrac{1}{2}D_{\un b}F^{\un a}{}_{\ov a\ov b}G^{\ov a}{}_{\un c\un d}\tilde G^{\ov b\un d\un b\un c}\big]$\allowbreak\ 
$+\tilde G_{\ov a\un a\un b\un c}\big[F^{\un b}{}_{\un d\un e}\big(D^{\ov a}F^{\un c}{}_{\ov b\ov c}G^{\un e\ov b\un a\ov c\un d}+2D^{\un c}F^{\un a}{}_{\ov b\ov c}G^{\ov a\ov b\un d\ov c\un e}-\tfrac{1}{2}D^{\un d}F^{\un e\ov a}{}_{\ov b}G^{\ov b\un c\un a}+D^{\un d}F^{\un e}{}_{\ov b\ov c}G^{\ov a\ov b\un c\ov c\un a}+D^{\un e}F^{\un a}{}_{\ov b\ov c}G^{\ov a\ov b\un d\ov c\un c}+\tfrac{1}{2}D^{\un e}F^{\un c\ov a}{}_{\ov b}G^{\ov b\un d\un a}-D^{\un e}F^{\un c}{}_{\ov b\ov c}G^{\ov a\ov b\un d\ov c\un a}\big)+G_{\un d\ov b}{}^{\un b}{}_{\ov c}{}^{\un c}\big(3G^{\ov a\ov c\un d\ov b\un a}-4\tilde G^{\ov b\ov c\un a\ov a\un d}+4\tilde G^{\ov b\ov c\un d\ov a\un a}+2G^{\un a\ov b\ov c\ov a\un d}-2G^{\un d\ov b\ov c\ov a\un a}+2G^{\un a\ov a\un d\ov b\ov c}-2G^{\un d\ov a\un a\ov b\ov c}\big)+F^{\ov a\un c}{}_{\un d}\big(D_{\ov b}F^{\un a}{}_{\ov c\ov d}\{-\tfrac{1}{2}G^{\un b\ov d\ov c\ov b\un d}-\tfrac{1}{2}G^{\un b\ov b\un d\ov d\ov c}\}+\tfrac{1}{2}D^{\un b}F_{\un e\ov b\ov c}G^{\un d\ov b\un e\ov c\un a}-4D_{\un e}F^{\un b}{}_{\ov b\ov c}G^{\un e\ov b\un a\ov c\un d}+20D_{\ov b}F^{\un b}{}_{\ov c\ov d}G^{\ov b\ov c\un a\ov d\un d}\big)+G^{\ov a}{}_{\ov b}{}^{\un b}{}_{\ov c\un d}\big(-G^{\un c\ov c\ov b\un a\un d}-7G^{\un a\ov c\un d\ov b\un c}-2G^{\un c\ov b\un a\ov c\un d}+2G^{\un c\ov c\un a\ov b\un d}+34G^{\un d\ov c\un a\ov b\un c}\big)+F^{\ov a}{}_{\un d\un e}\big(G^{\un e}{}_{\ov b}{}^{\un d}{}_{\ov c}{}^{\un c}\{2D^{\un a}F^{\un b\ov b\ov c}+2D^{\un b}F^{\un a\ov b\ov c}\}-2D^{\un b}F^{\un c}{}_{\ov b\ov c}G^{\un e\ov b\un d\ov c\un a}-\tfrac{1}{2}D^{\un b}F_{\ov b}{}^{\un c\un e}G^{\ov b\un a\un d}\big)+G_{\un d\ov b}{}^{\un c}{}_{\ov c}{}^{\un a}\big(-4\tilde G^{\ov b\ov c\un b\ov a\un d}+3G^{\un b\ov c\ov b\ov a\un d}+3G^{\un b\ov a\un d\ov c\ov b}-4G^{\un d\ov a\un b\ov c\ov b}\big)+G^{\ov a}{}_{\ov b\ov c\ov d}{}^{\un b}\big(11G^{\ov d\ov b\un a\ov c\un c}-\tfrac{1}{2}G^{\un c\ov c\ov b\ov d\un a}-\tfrac{1}{2}G^{\un c\ov d\un a\ov c\ov b}\big)+G_{\ov b\ov c\ov d}{}^{\ov a\un b}\big(10G^{\ov b\ov c\un a\ov d\un c}-4\tilde G^{\ov d\ov c\un a\ov b\un c}+4\tilde G^{\ov d\ov c\un c\ov b\un a}\big)+G^{\ov a\un b}{}_{\un d}\big(-\tfrac{1}{4}G^{\un c\un a\un d}+G^{\un c\un d\un a}-2G^{\un d\un c\un a}\big)+G^{\ov a}{}_{\un d}{}^{\un a}\big(-\tfrac{3}{16}G^{\un b\un c\un d}+\tfrac{9}{16}G^{\un b\un d\un c}-G^{\un d\un b\un c}\big)+G_{\ov b\un d}{}^{\un a}\big(-\tfrac{1}{2}G^{\un b\ov b\ov a\un c\un d}-\tfrac{1}{2}G^{\un b\ov a\un c\ov b\un d}+G^{\un b\ov b\un c\ov a\un d}\big)+G^{\un b}{}_{\ov b\un d\ov c}{}^{\un a}\big(G^{\ov a\ov c\un d\ov b\un c}-4G^{\un d\ov c\ov b\ov a\un c}+3G^{\un d\ov a\un c\ov b\ov c}\big)+G^{\un c}{}_{\ov b}{}^{\un a}{}_{\ov c\un d}\big(2\tilde G^{\ov c\ov b\un b\ov a\un d}+\tfrac{1}{2}G^{\un b\ov a\un d\ov b\ov c}+G^{\un d\ov a\un b\ov c\ov b}\big)+G_{\un d\ov b}{}^{\un a}{}_{\ov c}{}^{\un b}\big(-20\tilde G^{\ov c\ov b\un c\ov a\un d}+3G^{\un c\ov c\ov b\ov a\un d}+3G^{\un c\ov a\un d\ov c\ov b}\big)+F_{\ov b}{}^{\un c}{}_{\un d}\big(-\tfrac{11}{2}D^{\ov a}F^{\un b\ov b}{}_{\ov c}G^{\ov c\un a\un d}+22D^{\ov a}F^{\un b}{}_{\ov c\ov d}G^{\ov b\ov c\un a\ov d\un d}\big)+F_{\ov b\un d\un e}\big(-\tfrac{1}{2}D^{\un b}F^{\ov a\un c\un e}G^{\ov b\un a\un d}+D^{\un b}F^{\un c\ov a\ov b}G^{\un e\un d\un a}\big)+G_{\ov b\ov c\ov d}{}^{\ov a\un a}\big(10G^{\ov b\ov c\un b\ov d\un c}+2\tilde G^{\ov d\ov c\un c\ov b\un b}\big)+G_{\ov b\ov c}{}^{\un a}\big(2G^{\un b\ov b\ov c\ov a\un c}+2G^{\un b\ov a\un c\ov b\ov c}\big)+G^{\ov a}{}_{\ov b}{}^{\un a}{}_{\ov c\un d}\big(\tfrac{3}{2}G^{\un c\ov c\un d\ov b\un b}-10G^{\un d\ov c\un c\ov b\un b}\big)+G^{\ov a}{}_{\ov b\un d\ov c}{}^{\un a}\big(2G^{\un b\ov c\ov b\un c\un d}-\tfrac{3}{2}G^{\un b\ov c\un c\ov b\un d}\big)+G^{\ov a\un c}{}_{\un d}\big(\tfrac{3}{8}G^{\un a\un d\un b}-\tfrac{3}{4}G^{\un d\un a\un b}\big)+G^{\ov a}{}_{\un d}{}^{\un c}\big(-\tfrac{3}{8}G^{\un a\un d\un b}-\tfrac{1}{4}G^{\un d\un a\un b}\big)+G_{\un d\ov b}{}^{\un a}{}_{\ov c}{}^{\un c}\big(-2G^{\un d\ov b\ov c\ov a\un b}-4G^{\un d\ov a\un b\ov b\ov c}\big)+9G^{\ov a}{}_{\ov b\ov c\ov d}{}^{\un a}G^{\ov d\ov b\un b\ov c\un c}-G^{\ov a}{}_{\un d}{}^{\un b}G^{\un d\un c\un a}-G^{\un b\ov a}{}_{\un d\ov b\ov c}G^{\un c\ov c\un d\ov b\un a}\big]$\allowbreak\ 
$+F_{\ov a\un a\un b}\big[F^{\ov a}{}_{\un c\un d}\big(G^{\un b}{}_{\ov b}{}^{\un a}{}_{\ov c\un e}\{-2G^{\un d\ov b\un c\ov c\un e}+2G^{\un d\ov c\un c\ov b\un e}-2G^{\un d\ov c\un e\ov b\un c}\}+G^{\un b}{}_{\ov b\ov c\ov d}{}^{\un a}\{-\tfrac{1}{2}G^{\un d\ov c\ov b\ov d\un c}-G^{\un d\ov d\un c\ov c\ov b}\}+G^{\un d}{}_{\ov b\ov c\ov d}{}^{\un a}\{-\tfrac{1}{2}G^{\un b\ov c\ov b\ov d\un c}-G^{\un b\ov d\un c\ov c\ov b}\}-\tfrac{1}{2}G^{\un b}{}_{\ov b}{}^{\un a}{}_{\ov c\ov d}G^{\un d\ov b\un c\ov d\ov c}-\tfrac{1}{2}G^{\un b}{}_{\ov b}{}^{\un c}{}_{\ov c\ov d}G^{\un d\ov b\un a\ov d\ov c}+6G^{\un b}{}_{\ov b\un e\ov c}{}^{\un a}G^{\un d\ov b\un e\ov c\un c}-4G^{\un b}{}_{\ov b\un e\ov c}{}^{\un c}G^{\un d\ov c\un e\ov b\un a}-\tfrac{1}{4}G^{\un b\un a}{}_{\un e}G^{\un d\un c\un e}+\tfrac{1}{2}G^{\un b}{}_{\un e}{}^{\un a}G^{\un d\un e\un c}-\tfrac{1}{2}G^{\un b}{}_{\un e}{}^{\un c}G^{\un d\un e\un a}\big)+F^{\ov a\un b}{}_{\un c}\big(G_{\un d\ov b\un e\ov c}{}^{\un a}\{-G^{\un d\ov b\un e\ov c\un c}+G^{\un d\ov c\un e\ov b\un c}+G^{\un e\ov b\un d\ov c\un c}-G^{\un e\ov c\un d\ov b\un c}\}+G_{\ov b\ov c}{}^{\un a}\{G^{\ov b\ov c\un c}-G^{\ov c\ov b\un c}\}+G_{\un d\ov b\ov c\ov d}{}^{\un a}\{-\tfrac{1}{2}G^{\un d\ov c\ov b\ov d\un c}-G^{\un d\ov d\un c\ov c\ov b}\}-\tfrac{1}{2}G_{\un d\ov b}{}^{\un a}{}_{\ov c\ov d}G^{\un d\ov b\un c\ov d\ov c}\big)+F_{\un c\un d\un e}\big(G_{\ov b}{}^{\un c\un a}\{G^{\un d\ov a\un e\ov b\un b}-\tfrac{1}{2}G^{\un d\ov b\un e\ov a\un b}\}+\tilde G_{\ov b\ov c}{}^{\un c\ov a\un b}G^{\un d\ov c\un e\ov b\un a}-\tfrac{3}{16}G^{\ov a\un c\un a}G^{\un d\un e\un b}+2G^{\un c\ov a\un d}{}_{\ov b\ov c}G^{\un b\ov b\un a\ov c\un e}\big)+F_{\ov b}{}^{\un a}{}_{\un c}\big(G^{\ov a}{}_{\ov c\ov d\ov e}{}^{\un c}\{-\tfrac{3}{2}G^{\ov b\ov d\ov c\ov e\un b}-\tfrac{3}{2}G^{\ov e\ov d\ov c\ov b\un b}\}+G_{\ov c\un d}{}^{\un c}\{2G^{\un b\ov a\ov c\ov b\un d}+2G^{\un d\ov a\un b\ov b\ov c}\}+8G^{\ov b}{}_{\ov c\un d\ov d}{}^{\un c}G^{\un b\ov a\un d\ov c\ov d}\big)+F^{\ov a\un a}{}_{\un c}\big(G_{\ov b\ov c\ov d\ov e}{}^{\un b}\{-\tfrac{5}{2}G^{\ov b\ov d\ov c\ov e\un c}-2G^{\ov e\ov d\ov c\ov b\un c}\}-G^{\un b}{}_{\ov b\un d\ov c\un e}G^{\un c\ov c\un e\ov b\un d}-\tfrac{1}{8}G^{\un b}{}_{\un d\un e}G^{\un c\un e\un d}\big)+F_{\ov b\un c\un d}\big(\tilde G_{\ov c\ov d}{}^{\un c\ov a\un b}\{-2G^{\un d\ov d\ov c\ov b\un a}-2G^{\un d\ov b\un a\ov d\ov c}\}+2G^{\ov b\ov a\un d}G^{\un b\un a\un c}\big)\big]$\allowbreak\ 
$+F_{\un a\un b\un c}\big[F^{\un c}{}_{\un d\un e}\big(G^{\un b}{}_{\ov a}{}^{\un d}{}_{\ov b\ov c}\{G^{\ov a\ov b\un a\ov c\un e}+G^{\ov a\ov c\un e\ov b\un a}-\tfrac{1}{2}\tilde G^{\ov c\ov b\un a\ov a\un e}+\tfrac{1}{2}\tilde G^{\ov c\ov b\un e\ov a\un a}\}+2G_{\ov a\ov b}{}^{\un d}G^{\un a\ov a\un b\ov b\un e}+14G_{\ov a\ov b}{}^{\un a}{}_{\ov c}{}^{\un d}G^{\ov a\ov b\un b\ov c\un e}-G_{\ov a}{}^{\un a\un e}G^{\ov a\un b\un d}\big)+F^{\un a}{}_{\un d\un e}\big(G_{\ov a\ov b}{}^{\un d}{}_{\ov c}{}^{\un e}\{-24\tilde G^{\ov b\ov c\un c\ov a\un b}-2G^{\un b\ov a\un c\ov b\ov c}\}-\tfrac{1}{2}\tilde G_{\ov a\ov b}{}^{\un e}{}_{\ov c}{}^{\un d}G^{\un b\ov c\un c\ov b\ov a}-\tfrac{1}{4}G_{\ov a}{}^{\un b\un e}G^{\ov a\un d\un c}-\tfrac{1}{2}G^{\un b}{}_{\ov a}{}^{\un c}{}_{\ov b\un f}G^{\un e\ov b\un f\ov a\un d}+\tfrac{1}{8}G^{\un b}{}_{\un f}{}^{\un e}G^{\un c\un f\un d}\big)+F_{\un d\un e\un f}\big(2G^{\un a}{}_{\ov a}{}^{\un b}{}_{\ov b}{}^{\un c}G^{\un d\ov a\un e\ov b\un f}+2G^{\un a}{}_{\ov a}{}^{\un b}{}_{\ov b}{}^{\un e}G^{\un d\ov b\un f\ov a\un c}-\tfrac{1}{4}G^{\un a\un b\un f}G^{\un d\un e\un c}\big)+F^{\un b}{}_{\un d\un e}\big(20G_{\ov a\ov b}{}^{\un a}{}_{\ov c}{}^{\un c}G^{\ov a\ov b\un e\ov c\un d}+20G_{\ov a\ov b}{}^{\un a}{}_{\ov c}{}^{\un e}G^{\ov a\ov c\un d\ov b\un c}\big)\big]$
\end{flushleft}

\paragraph*{Terms with 7 fluxes and 1 derivative (1373 terms).}\nopagebreak
\begin{flushleft}\scriptsize
$G_{\ov a\un a\ov b\un b}\big[F_{\un c}\big(F^{\un a}\{F_{\un d}{}^{\ov b}{}_{\ov c}\big[-2F^{\un b\un c}{}_{\un e}D^{\un e}F^{\un d\ov a\ov c}+4G^{\un b\ov c\ov a\un c\un d}+4G^{\un c\ov c\ov a\un d\un b}-4G^{\un d\ov a\ov c\un c\un b}+4G^{\un b\ov a\un c\ov c\un d}-2G^{\un c\ov a\un b\ov c\un d}+4G^{\un c\ov a\un d\ov c\un b}+4G^{\un d\ov a\un b\ov c\un c}-4G^{\un d\ov a\un c\ov c\un b}\big]+F_{\ov c}{}^{\un b}{}_{\un d}\big[4G^{\ov c\ov a\un d\ov b\un c}+4\tilde G^{\ov b\ov a\un c\ov c\un d}-2G^{\un c\ov b\ov a\ov c\un d}+4G^{\un d\ov b\ov a\ov c\un c}-2G^{\un c\ov c\un d\ov b\ov a}+4G^{\un d\ov c\un c\ov b\ov a}\big]+F_{\un d}{}^{\ov a}{}_{\ov c}\big[8G^{\un b\ov b\ov c\un c\un d}-8G^{\un b\ov b\un c\ov c\un d}+3G^{\un c\ov b\un b\ov c\un d}-4G^{\un d\ov b\un c\ov c\un b}\big]+F_{\un d}{}^{\ov a\ov b}\big[-2G^{\un b\un c\un d}-\tfrac{3}{4}G^{\un c\un d\un b}\big]+G^{\ov a\un b}{}_{\ov c\un d}\big[-6D^{\un c}F^{\un d\ov b\ov c}+12D^{\un d}F^{\un c\ov b\ov c}\big]+G^{\ov b\un b}{}_{\ov c\un d}\big[5D^{\un c}F^{\un d\ov a\ov c}-8D^{\un d}F^{\un c\ov a\ov c}\big]+G^{\ov b\un c}{}_{\ov c\un d}\big[-4D^{\un b}F^{\un d\ov a\ov c}+12D^{\un d}F^{\un b\ov a\ov c}\big]+G^{\un b}{}_{\un d}\big[\tfrac{5}{4}D^{\un c}F^{\un d\ov a\ov b}-2D^{\un d}F^{\un c\ov a\ov b}\big]+G^{\un c}{}_{\un d}\big[-2D^{\un b}F^{\un d\ov a\ov b}+D^{\un d}F^{\un b\ov a\ov b}\big]-4F^{\ov a\un b}{}_{\un d}G^{\ov b\un c\un d}+2F^{\ov a\un c}{}_{\un d}G^{\ov b\un b\un d}+4F^{\un b}{}_{\un d\un e}G^{\un d\ov a\un c\ov b\un e}+2F^{\un c}{}_{\un d\un e}G^{\un d\ov b\un b\ov a\un e}-4D^{\ov a}F^{\un b}{}_{\ov c\ov d}G^{\ov c\ov d\ov b\un c}+2D^{\ov a}F^{\un c}{}_{\ov c\ov d}G^{\ov c\ov d\ov b\un b}+4D^{\un b}F^{\un c}{}_{\un d\un e}G^{\ov a\un d\ov b\un e}-4D_{\ov c}F_{\un d}{}^{\ov a\ov b}\tilde G^{\ov c\un b\un c\un d}\}+F_{\un d}{}^{\ov a\ov b}\{F^{\un b}{}_{\ov c\ov d}\big[\tfrac{13}{16}F^{\un a\un c\un d}D_{\un e}F^{\un e\ov c\ov d}-\tfrac{1}{2}G^{\un d\ov d\ov c\un c\un a}-\tfrac{1}{2}G^{\un a\ov d\un c\ov c\un d}\big]+D_{\un e}F_{\ov c}{}^{\un b\un e}\big[-3G^{\ov c\un c\un a\un d}+6G^{\ov c\un d\un a\un c}-\tfrac{3}{2}\tilde G^{\ov c\un c\un a\un d}\big]+F^{\un a\un d}{}_{\un e}\big[-\tfrac{1}{2}F_{\ov c}{}^{\un b}{}_{\un f}D^{\un f}F^{\ov c\un c\un e}-\tfrac{3}{16}G^{\un b\un c\un e}\big]+F^{\un b\un d}{}_{\un e}\big[\tfrac{7}{16}G^{\un e\un a\un c}+\tfrac{3}{16}G^{\un e\un c\un a}\big]+G^{\un b}{}_{\un e}\big[-\tfrac{1}{2}D^{\un d}F^{\un a\un c\un e}+\tfrac{3}{16}D^{\un e}F^{\un a\un c\un d}\big]+\tfrac{9}{16}F^{\un a\un c\un d}F_{\un e\ov c\ov d}D^{\un e}F^{\un b\ov c\ov d}-F^{\un a\un c}{}_{\un e}G^{\un d\un b\un e}+\tfrac{7}{16}F^{\un c}{}_{\ov c\ov d}G^{\un b\ov d\ov c\un a\un d}-\tfrac{1}{2}F_{\ov c}{}^{\un b}{}_{\un e}F^{\ov c\un c}{}_{\un f}D^{\un e}F^{\un a\un d\un f}-\tfrac{9}{16}D^{\un b}F^{\un a\un d}{}_{\un e}G^{\un c\un e}+\tfrac{13}{16}D_{\un e}F^{\un b\un d\un e}G^{\un a\un c}-3D_{\un e}F_{\ov c}{}^{\un d\un e}\tilde G^{\ov c\un a\un b\un c}\}+F_{\un d}{}^{\ov b}{}_{\ov c}\{F^{\un a\un b}{}_{\un e}\big[G^{\un d\ov c\ov a\un c\un e}-2G^{\un e\ov c\ov a\un c\un d}-2G^{\un d\ov c\un c\ov a\un e}+\tfrac{3}{2}G^{\un e\ov c\un c\ov a\un d}\big]+F^{\un a\ov a}{}_{\ov d}\big[G^{\un d\ov c\ov d\un c\un b}+3G^{\un b\ov c\un c\ov d\un d}-G^{\un d\ov c\un c\ov d\un b}\big]+F^{\un a\un c}{}_{\un e}\big[-G^{\un b\ov c\ov a\un e\un d}+G^{\un b\ov a\un d\ov c\un e}-4G^{\un b\ov c\un d\ov a\un e}\big]+F^{\un d\ov c}{}_{\ov d}\big[-2G^{\un b\ov d\ov a\un c\un a}-3G^{\un a\ov d\un c\ov a\un b}+G^{\un b\ov d\un c\ov a\un a}\big]+G^{\un a\un c}\big[-\tfrac{11}{8}D^{\un b}F^{\un d\ov a\ov c}+\tfrac{11}{4}D^{\un d}F^{\un b\ov a\ov c}\big]-6F^{\un a\un b\un c}G^{\ov a\ov c\un d}+2F^{\un a\un d}{}_{\un e}G^{\un b\ov c\un c\ov a\un e}+F^{\un b\un c}{}_{\un e}G^{\un d\ov c\ov a\un e\un a}-2D^{\un b}F^{\un a\un c}{}_{\un e}G^{\ov a\un e\ov c\un d}\}+F_{\ov c}{}^{\un b}{}_{\un d}\{D_{\un e}F^{\un e\ov a\ov b}\big[3G^{\ov c\un c\un a\un d}-3G^{\ov c\un d\un a\un c}+\tfrac{3}{2}\tilde G^{\ov c\un a\un c\un d}\big]+F^{\ov c\un d}{}_{\un e}\big[-G^{\un a\ov a\un c\ov b\un e}+G^{\un a\ov b\un c\ov a\un e}\big]+F^{\un a\ov a}{}_{\ov d}\big[-2G^{\un d\ov b\ov d\ov c\un c}-2G^{\un d\ov c\un c\ov b\ov d}\big]+F^{\un a\ov b}{}_{\ov d}\big[-2G^{\un d\ov d\ov a\ov c\un c}-2G^{\un d\ov c\un c\ov d\ov a}\big]+D^{\un d}F_{\un e}{}^{\ov a\ov b}\big[-4G^{\ov c\un c\un a\un e}+4G^{\ov c\un e\un a\un c}\big]-F^{\un a\un c}{}_{\un e}G^{\un d\ov c\un e\ov b\ov a}+F^{\un d\ov c}{}_{\ov d}G^{\un a\ov d\un c\ov b\ov a}-2D^{\un a}F^{\un d\ov c}{}_{\ov d}G^{\ov a\ov b\ov d\un c}-4D^{\un d}F^{\un a\ov a}{}_{\ov d}G^{\ov b\ov d\ov c\un c}+8D^{\un d}F^{\un a\ov b}{}_{\ov d}G^{\ov a\ov d\ov c\un c}+D^{\un d}F^{\un a\un c}{}_{\un e}G^{\ov a\ov b\ov c\un e}\}+F^{\un a\un c}{}_{\un d}\{G^{\ov b\un d}{}_{\ov c\un e}\big[D^{\un b}F^{\un e\ov a\ov c}+D^{\un e}F^{\un b\ov a\ov c}\big]-3F^{\un b\ov a}{}_{\ov c}G^{\ov b\ov c\un d}+3F^{\un b\un d}{}_{\un e}G^{\ov a\ov b\un e}-\tfrac{9}{2}F^{\un d\ov a}{}_{\ov c}G^{\ov b\ov c\un b}+D^{\un b}F_{\un e}{}^{\ov a\ov b}G^{\un d\un e}-4D^{\un b}F_{\un e}{}^{\ov b}{}_{\ov c}G^{\ov a\un d\ov c\un e}-3D_{\un e}F^{\un b\un e}{}_{\un f}G^{\ov a\un d\ov b\un f}-\tfrac{3}{2}D_{\un e}F^{\un e\ov a\ov b}G^{\un b\un d}-\tfrac{3}{2}D_{\un e}F^{\un e\ov a}{}_{\ov c}G^{\ov b\un b\ov c\un d}\}+F^{\un b}{}_{\un d\un e}\{F^{\un d}\big[-8G^{\un a\ov a\un c\ov b\un e}+4G^{\un c\ov a\un a\ov b\un e}\big]+G^{\ov a}{}_{\un f}{}^{\ov b\un e}\big[-D^{\un d}F^{\un a\un c\un f}+D^{\un f}F^{\un a\un c\un d}\big]+\tfrac{1}{2}F^{\un a\ov a}{}_{\ov c}G^{\un d\ov b\un c\ov c\un e}+F^{\un a\ov b}{}_{\ov c}G^{\un d\ov c\un c\ov a\un e}+F^{\un a\un e}{}_{\un f}G^{\un d\ov b\un c\ov a\un f}-\tfrac{13}{8}D^{\un d}F^{\un e\ov a\ov b}G^{\un a\un c}\}+F_{\un d}\{D_{\ov c}F^{\un d\ov a\ov b}\big[8G^{\ov c\un b\un a\un c}-4G^{\ov c\un c\un a\un b}-2\tilde G^{\ov c\un c\un a\un b}\big]+G^{\un b\un c}\big[2D^{\un a}F^{\un d\ov a\ov b}-D^{\un d}F^{\un a\ov a\ov b}\big]-2D_{\ov c}F^{\un a\un b\un d}G^{\ov a\ov b\ov c\un c}\}+F_{\ov c\un d\un e}\{D^{\un e}F^{\un d\ov a\ov b}\big[-6G^{\ov c\un b\un a\un c}+3G^{\ov c\un c\un a\un b}-3\tilde G^{\ov c\un a\un b\un c}+\tfrac{3}{2}\tilde G^{\ov c\un c\un a\un b}\big]+\tfrac{3}{2}D^{\un e}F^{\un a\un b\un d}G^{\ov a\ov b\ov c\un c}\}+G_{\ov c\un d}{}^{\un a\un c}\{-4D^{\ov c}F^{\un d\ov a\ov b}F^{\un b}+2G^{\un b\ov b\ov a\ov c\un d}-4G^{\un d\ov a\ov b\ov c\un b}+2G^{\un b\ov c\un d\ov b\ov a}-2G^{\un d\ov c\un b\ov a\ov b}\}+G^{\ov b\un a}{}_{\ov c\un d}\{3G^{\un b\ov c\ov a\un c\un d}-G^{\un d\ov c\ov a\un c\un b}-2G^{\un b\ov c\un c\ov a\un d}+2G^{\un d\ov c\un c\ov a\un b}\}+G_{\ov c}{}^{\un c\un a}{}_{\un d}\{8D^{\ov c}F^{\un d\ov a\ov b}F^{\un b}+4G^{\un b\ov a\ov b\ov c\un d}+4G^{\un b\ov c\un d\ov a\ov b}+2G^{\un d\ov c\un b\ov b\ov a}\}+G_{\un d\ov c}{}^{\un c\ov b\ov a}\{-2G^{\ov c\un b\un a\un d}+G^{\ov c\un d\un a\un b}-\tilde G^{\ov c\un a\un b\un d}+\tfrac{1}{2}\tilde G^{\ov c\un d\un a\un b}\}+G^{\un c}{}_{\un d}\{\tfrac{13}{16}F^{\un a\un b\un d}D_{\un e}F^{\un e\ov a\ov b}-\tfrac{9}{8}G^{\un a\ov b\ov a\un d\un b}+\tfrac{9}{8}G^{\un a\ov b\un d\ov a\un b}-\tfrac{9}{8}G^{\un b\ov b\un d\ov a\un a}\}+F^{\un a\un b\un c}\{-6F_{\un d\un e\un f}G^{\un d\ov a\un e\ov b\un f}+\tfrac{7}{16}D_{\un d}F_{\un e}{}^{\ov a\ov b}G^{\un d\un e}-7D_{\un d}F_{\un e}{}^{\ov a}{}_{\ov c}G^{\ov b\un e\ov c\un d}\}+F_{\un d}{}^{\ov a}{}_{\ov c}\{-\tfrac{11}{8}D^{\un b}F^{\un d\ov b\ov c}G^{\un a\un c}-\tfrac{1}{2}D^{\un d}F^{\un a\un c}{}_{\un e}G^{\ov b\un b\ov c\un e}-\tfrac{3}{2}D_{\un e}F^{\un a\un c\un d}G^{\ov b\un e\ov c\un b}\}+G^{\un a}{}_{\un d}\{-\tfrac{3}{8}G^{\un d\ov b\ov a\un c\un b}-\tfrac{1}{2}G^{\un b\ov b\un c\ov a\un d}+\tfrac{3}{8}G^{\un d\ov b\un c\ov a\un b}\}+G^{\un b}{}_{\un d}\{-\tfrac{1}{2}G^{\un a\ov b\ov a\un c\un d}+\tfrac{1}{2}G^{\un a\ov b\un c\ov a\un d}-\tfrac{3}{8}G^{\un d\ov b\un c\ov a\un a}\}+D_{\un d}F_{\ov c}{}^{\un b\un d}\{-6F^{\un a\ov a}{}_{\ov d}G^{\ov b\ov d\ov c\un c}+6F^{\un a\ov b}{}_{\ov d}G^{\ov a\ov d\ov c\un c}\}+F^{\un b}\{6D_{\ov c}F^{\un a\ov a}{}_{\ov d}G^{\ov b\ov d\ov c\un c}-12D_{\ov c}F^{\un a\ov b}{}_{\ov d}G^{\ov a\ov d\ov c\un c}\}+G_{\ov c\ov d}{}^{\ov a\un a}\{-\tfrac{1}{2}G^{\un b\ov d\ov c\ov b\un c}-\tfrac{1}{2}G^{\un b\ov b\un c\ov d\ov c}\}+G_{\ov c\ov d}{}^{\ov b\un c}\{-G^{\un b\ov d\ov c\ov a\un a}-G^{\un b\ov a\un a\ov d\ov c}\}+G^{\ov a\un b\ov b}{}_{\un d}\{\tfrac{7}{8}G^{\un d\un a\un c}+\tfrac{3}{8}G^{\un d\un c\un a}\}+G^{\ov a}{}_{\un d}{}^{\ov b\un b}\{-\tfrac{7}{8}G^{\un d\un a\un c}-\tfrac{3}{8}G^{\un d\un c\un a}\}+G^{\ov b\un b}{}_{\ov c\un d}\{-2G^{\un a\ov c\ov a\un c\un d}-2G^{\un a\ov a\un c\ov c\un d}\}+G_{\un d}{}^{\ov b\ov a}{}_{\ov c}{}^{\un c}\{-\tilde G^{\ov c\un a\un b\un d}+\tfrac{1}{2}\tilde G^{\ov c\un d\un a\un b}\}+G^{\un a\un c}\{-\tfrac{13}{8}G^{\ov a\ov b\un b}+\tfrac{13}{8}G^{\ov b\ov a\un b}\}+\tfrac{3}{2}F^{\un a\un b}{}_{\un d}D_{\un e}F_{\ov c}{}^{\un d\un e}G^{\ov a\ov b\ov c\un c}-2F^{\un a}{}_{\un d\un e}F^{\un b\ov b}{}_{\ov c}G^{\un d\ov c\un c\ov a\un e}-F^{\un b\ov a}{}_{\ov c}D_{\un d}F^{\un a\un c}{}_{\un e}G^{\ov b\un d\ov c\un e}+F^{\un b\un c}{}_{\un d}D_{\un e}F^{\un a\un d}{}_{\un f}G^{\ov a\un f\ov b\un e}+G^{\ov b}{}_{\un d\ov c}{}^{\un a}G^{\un b\ov c\ov a\un c\un d}-2G^{\ov b}{}_{\un d\ov c}{}^{\un b}G^{\un a\ov c\un c\ov a\un d}-\tilde G_{\ov c}{}^{\un a\un c}{}_{\un d}G^{\un b\ov c\un d\ov b\ov a}\big)+F^{\un a}\big(F_{\un c}{}^{\ov a}{}_{\ov c}\{F_{\un d}{}^{\ov b}{}_{\ov d}\big[-8D^{\un d}F^{\un c\ov c\ov d}F^{\un b}-4G^{\un b\ov d\ov c\un c\un d}+4G^{\un c\ov d\ov c\un d\un b}+4G^{\un d\ov d\ov c\un c\un b}-\tfrac{7}{2}G^{\un b\ov c\un c\ov d\un d}-\tfrac{9}{2}G^{\un b\ov d\un d\ov c\un c}-2G^{\un c\ov c\un b\ov d\un d}-2G^{\un c\ov d\un d\ov c\un b}+7G^{\un d\ov d\un b\ov c\un c}\big]+F^{\un b}{}_{\un d\un e}\big[3G^{\un d\ov b\un c\ov c\un e}-6G^{\un d\ov b\un e\ov c\un c}-4G^{\un d\ov c\un c\ov b\un e}+3G^{\un d\ov c\un e\ov b\un c}\big]+F^{\un c\ov c}{}_{\ov d}\big[-9G^{\ov b\ov d\un b}+3G^{\ov d\ov b\un b}\big]+D_{\un d}F^{\un b\un d}{}_{\un e}\big[3G^{\ov b\un c\ov c\un e}-6G^{\ov b\un e\ov c\un c}\big]+G^{\ov b}{}_{\un d}{}^{\ov c}{}_{\un e}\big[4D^{\un c}F^{\un b\un d\un e}+4D^{\un e}F^{\un b\un c\un d}\big]+G^{\ov b}{}_{\un d\ov d}{}^{\un b}\big[-4D^{\un c}F^{\un d\ov c\ov d}-5D^{\un d}F^{\un c\ov c\ov d}\big]+G^{\ov c\un c}{}_{\ov d\un d}\big[-\tfrac{9}{2}D^{\un b}F^{\un d\ov b\ov d}-4D^{\un d}F^{\un b\ov b\ov d}\big]+G^{\un b}{}_{\un d}\big[-\tfrac{9}{8}D^{\un c}F^{\un d\ov b\ov c}-\tfrac{5}{8}D^{\un d}F^{\un c\ov b\ov c}\big]+6F^{\un b\un c}{}_{\un d}G^{\ov c\ov b\un d}+3F^{\un c}{}_{\un d\un e}G^{\un d\ov b\ov c\un e\un b}-2D^{\un c}F_{\un d}{}^{\ov b}{}_{\ov d}G^{\ov c\un b\ov d\un d}\}+F_{\un c}{}^{\ov b}{}_{\ov c}\{F^{\un b}{}_{\un d\un e}\big[-3G^{\un d\ov a\ov c\un e\un c}-3G^{\un d\ov a\un c\ov c\un e}+3G^{\un d\ov a\un e\ov c\un c}\big]+F_{\ov d}{}^{\un b}{}_{\un d}\big[4G^{\un c\ov a\ov c\ov d\un d}+4G^{\un c\ov d\un d\ov a\ov c}\big]+G^{\ov c\un c}{}_{\ov d\un d}\big[-\tfrac{7}{2}D^{\un b}F^{\un d\ov a\ov d}+5D^{\un d}F^{\un b\ov a\ov d}\big]+G^{\un b}{}_{\un d}\big[2D^{\un c}F^{\un d\ov a\ov c}-\tfrac{5}{8}D^{\un d}F^{\un c\ov a\ov c}\big]+9F^{\un b\ov a}{}_{\ov d}G^{\ov d\ov c\un c}-5F^{\un c}{}_{\un d\un e}G^{\un d\ov a\un b\ov c\un e}+5D^{\un c}F_{\un d}{}^{\ov a}{}_{\ov d}G^{\ov c\un b\ov d\un d}+\tfrac{3}{2}D_{\un d}F^{\un b\un d}{}_{\un e}G^{\ov a\un e\ov c\un c}-7D_{\un d}F^{\un c\ov c}{}_{\ov d}G^{\ov a\un b\ov d\un d}-3D_{\un d}F^{\un d\ov a}{}_{\ov d}G^{\ov c\un c\ov d\un b}\}+G^{\ov b}{}_{\un c\ov c\un d}\{-\tfrac{9}{2}F^{\un b\ov a\ov c}D_{\un e}F^{\un c\un d\un e}+6F^{\un b\un c\un d}D_{\un e}F^{\un e\ov a\ov c}+4F^{\un b\un c}{}_{\un e}D^{\un e}F^{\un d\ov a\ov c}-4D^{\un d}F^{\un c\ov a\ov c}F^{\un b}-4G^{\un b\ov a\ov c\un d\un c}+4G^{\un c\ov a\ov c\un d\un b}-4G^{\un d\ov c\ov a\un c\un b}-2G^{\un b\ov a\un c\ov c\un d}+4G^{\un b\ov a\un d\ov c\un c}+5G^{\un c\ov a\un b\ov c\un d}-4G^{\un c\ov a\un d\ov c\un b}-6G^{\un d\ov a\un b\ov c\un c}-10G^{\un d\ov c\un c\ov a\un b}\}+F_{\un c\ov c\ov d}\{D_{\un d}F^{\un d\ov c\ov d}\big[-\tfrac{13}{16}F^{\un b\un c}{}_{\un e}F^{\un e\ov a\ov b}+\tfrac{13}{8}G^{\ov a\un b\ov b\un c}-\tfrac{13}{8}G^{\ov a\un c\ov b\un b}\big]+D^{\un c}F_{\un d}{}^{\ov c\ov d}\big[\tfrac{9}{8}G^{\ov a\un b\ov b\un d}-\tfrac{9}{8}G^{\ov a\un d\ov b\un b}\big]+\tfrac{9}{16}F_{\un d}{}^{\ov a\ov b}G^{\un c\ov d\ov c\un d\un b}-4D^{\un c}F_{\un d}{}^{\ov a\ov d}G^{\ov b\un d\ov c\un b}-\tfrac{3}{2}D_{\un d}F^{\ov a\un c\un d}G^{\ov c\ov d\ov b\un b}+3D_{\un d}F^{\ov d\un b\un d}G^{\ov a\ov b\ov c\un c}\}+G_{\un c\un d}\{3F^{\ov a\un b\un d}D_{\un e}F^{\ov b\un c\un e}+F^{\un b\un d}{}_{\un e}D^{\un e}F^{\un c\ov a\ov b}+\tfrac{3}{2}F^{\un c\ov a\ov b}D_{\un e}F^{\un b\un d\un e}-\tfrac{7}{16}F_{\un e}{}^{\ov a\ov b}D^{\un c}F^{\un b\un d\un e}-\tfrac{7}{8}G^{\un c\ov b\ov a\un d\un b}-\tfrac{7}{8}G^{\un b\ov a\un d\ov b\un c}+\tfrac{5}{4}G^{\un d\ov a\un b\ov b\un c}-\tfrac{7}{8}G^{\un d\ov a\un c\ov b\un b}+\tfrac{7}{8}G^{\un d\ov b\un c\ov a\un b}\}+F_{\un c\un d\un e}\{9F^{\un b\ov a}{}_{\ov c}G^{\un c\ov c\un d\ov b\un e}-6F^{\un b\ov b}{}_{\ov c}G^{\un c\ov a\un e\ov c\un d}+3F^{\un b\un e}{}_{\un f}G^{\un c\ov a\un d\ov b\un f}-3D^{\un c}F^{\un b\un d}{}_{\un f}G^{\ov a\un e\ov b\un f}+3D^{\un c}F^{\un d\ov a}{}_{\ov c}G^{\ov b\un e\ov c\un b}+\tfrac{3}{2}D^{\un c}F^{\un e\ov a\ov b}G^{\un b\un d}\}+F_{\ov c}{}^{\un b}{}_{\un c}\{F^{\ov c\un c}{}_{\un d}\big[-3G^{\ov a\ov b\un d}+3G^{\ov b\ov a\un d}\big]-2D^{\un c}F_{\un d}{}^{\ov c}{}_{\ov d}G^{\ov a\ov b\ov d\un d}-\tfrac{3}{2}D_{\un d}F^{\un c\un d}{}_{\un e}G^{\ov a\ov b\ov c\un e}+3D_{\un d}F^{\un d\ov c}{}_{\ov d}G^{\ov a\ov b\ov d\un c}-3D_{\un d}F_{\un e}{}^{\ov a\ov b}G^{\ov c\un c\un d\un e}\}+G^{\ov a}{}_{\un c\ov c\un d}\{-3F^{\un b\un c}{}_{\un e}D^{\un e}F^{\un d\ov b\ov c}+4G^{\un c\ov b\un d\ov c\un b}+4G^{\un c\ov c\un b\ov b\un d}-4G^{\un d\ov b\un c\ov c\un b}-4G^{\un d\ov c\un b\ov b\un c}\}+F_{\un c}{}^{\ov a\ov b}\{F^{\un b}{}_{\un d\un e}\big[-G^{\un d\un c\un e}-\tfrac{3}{2}G^{\un d\un e\un c}\big]-\tfrac{3}{2}F^{\un b}{}_{\ov c\ov d}G^{\ov d\ov c\un c}-2D_{\un d}F^{\un c}{}_{\ov c\ov d}G^{\ov c\un d\ov d\un b}\}+G^{\ov a}{}_{\un c}{}^{\ov b}{}_{\un d}\{-3F^{\un b\un d}{}_{\un e}D_{\un f}F^{\un c\un e\un f}-\tfrac{7}{8}G^{\un c\un b\un d}-\tfrac{9}{8}G^{\un c\un d\un b}+2G^{\un d\un b\un c}\}+G_{\ov c\un c\ov d\un d}\{F^{\un b\ov b\ov d}\big[7D^{\un c}F^{\un d\ov a\ov c}-4D^{\un d}F^{\un c\ov a\ov c}\big]+7F^{\un b\ov a\ov d}D^{\un d}F^{\un c\ov b\ov c}+2F^{\un b\ov c\ov d}D^{\un c}F^{\un d\ov a\ov b}\}+G_{\ov c\un c}{}^{\un b}{}_{\un d}\{-4G^{\un c\ov a\ov b\ov c\un d}-2G^{\un d\ov b\ov a\ov c\un c}-4G^{\un c\ov c\un d\ov a\ov b}-2G^{\un d\ov c\un c\ov b\ov a}\}+G_{\ov c\ov d}{}^{\ov b}{}_{\un c}\{2G^{\un c\ov d\ov c\ov a\un b}-G^{\un b\ov a\un c\ov d\ov c}+2G^{\un c\ov a\un b\ov d\ov c}\}+G^{\ov a}{}_{\ov c\ov d\un c}\{2G^{\un b\ov b\ov c\ov d\un c}+2G^{\un b\ov d\un c\ov b\ov c}\}+G^{\ov b}{}_{\ov c\ov d\un c}\{-2G^{\un b\ov c\ov a\ov d\un c}-2G^{\un b\ov d\un c\ov c\ov a}\}+G_{\ov c\ov d}{}^{\ov a}{}_{\un c}\{-G^{\un c\ov d\ov c\ov b\un b}-G^{\un c\ov b\un b\ov d\ov c}\}+G^{\ov a}{}_{\ov c\un c}\{-6G^{\ov b\un b\ov c\un c}+6G^{\ov b\un c\ov c\un b}\}+\tilde G_{\ov c}{}^{\un b}{}_{\un c\un d}\{-3G^{\un c\ov a\ov b\ov c\un d}-3G^{\un c\ov c\un d\ov a\ov b}\}+G^{\un b}{}_{\un c}\{-\tfrac{3}{2}G^{\ov a\ov b\un c}+\tfrac{3}{2}G^{\ov b\ov a\un c}\}+3F^{\ov a\un b}{}_{\un c}F^{\ov b}{}_{\un d\un e}G^{\un e\un d\un c}-\tfrac{3}{2}F^{\ov a}{}_{\un c\un d}D^{\un d}F^{\un c}{}_{\ov c\ov d}G^{\ov c\ov d\ov b\un b}-4F_{\ov c\un c\un d}F^{\un b}G^{\ov c\ov b\un d\ov a\un c}-6G^{\ov b}{}_{\ov c\un c}G^{\ov a\un c\ov c\un b}-6G_{\ov c}{}^{\ov b}{}_{\un c}G^{\ov a\un b\ov c\un c}\big)+F_{\un c\ov c\ov d}\big(F^{\un a}{}_{\un d\un e}\{F^{\un c\ov a\ov d}\big[2G^{\un d\ov b\ov c\un e\un b}-3G^{\un d\ov b\un e\ov c\un b}-G^{\un d\ov c\un b\ov b\un e}+G^{\un d\ov c\un e\ov b\un b}\big]+F^{\ov c\un b\un c}G^{\un d\ov d\un e\ov a\ov b}+\tfrac{1}{2}F^{\un c\ov a\ov b}G^{\un d\ov d\ov c\un e\un b}-F^{\un c\ov b\ov c}G^{\un d\ov d\ov a\un e\un b}+10F^{\un d\ov a\ov b}G^{\un c\ov c\un b\ov d\un e}-F^{\un e\ov a\ov b}G^{\un b\ov d\ov c\un d\un c}-4D^{\un d}F^{\un c\ov a\ov b}G^{\ov c\un b\ov d\un e}\}+F_{\un d}{}^{\ov a\ov b}\{\tfrac{41}{16}F^{\un b\un c}{}_{\un e}G^{\un e\ov d\ov c\un d\un a}-F^{\un b\un d}{}_{\un e}G^{\un e\ov d\ov c\un a\un c}-2F^{\un c\un d}{}_{\un e}G^{\un b\ov d\ov c\un a\un e}+2D^{\ov c}F^{\un b\un d}{}_{\un e}G^{\ov d\un c\un a\un e}-2D^{\un b}F^{\un a\un c}{}_{\un e}G^{\ov c\un d\ov d\un e}\}+G^{\ov c}{}_{\ov e}{}^{\ov a\un a}\{-10G^{\ov b\ov d\un c\ov e\un b}-16G^{\ov b\ov e\un b\ov d\un c}-12\tilde G^{\ov d\ov e\un c\ov b\un b}+16G^{\un c\ov d\ov e\ov b\un b}+12G^{\un c\ov b\un b\ov d\ov e}\}+G^{\ov d}{}_{\ov e}{}^{\ov b\un a}\{-4F^{\ov a\un b}{}_{\un d}D^{\un d}F^{\un c\ov c\ov e}-4G^{\ov a\ov c\un c\ov e\un b}+24G^{\ov a\ov e\un c\ov c\un b}-16\tilde G^{\ov e\ov c\un b\ov a\un c}\}+G^{\ov b\un a\ov c}{}_{\un d}\{-16G^{\un b\ov a\un d\ov d\un c}+16G^{\un b\ov d\un c\ov a\un d}-32G^{\un c\ov d\un b\ov a\un d}-16G^{\un d\ov d\un b\ov a\un c}\}+G^{\ov b\un b\ov c}{}_{\un d}\{-56G^{\un a\ov a\un c\ov d\un d}+28G^{\un c\ov a\un a\ov d\un d}-28G^{\un c\ov d\un d\ov a\un a}-20G^{\un d\ov a\un a\ov d\un c}\}+G^{\ov b}{}_{\un d}{}^{\ov c\un c}\{16G^{\un a\ov a\un b\ov d\un d}-32G^{\un a\ov a\un d\ov d\un b}-8G^{\un b\ov d\un a\ov a\un d}+24G^{\un d\ov d\un a\ov a\un b}\}+F^{\un c\ov a\ov d}\{F_{\un d}{}^{\ov b}{}_{\ov e}\big[-8G^{\un b\ov e\ov c\un a\un d}-40G^{\un d\ov e\ov c\un a\un b}\big]+8D^{\un b}F^{\un a}{}_{\un d\un e}G^{\ov b\un d\ov c\un e}\}+G^{\ov a\ov b}{}_{\ov e}{}^{\un b}\{2G^{\un a\ov d\ov c\ov e\un c}+8G^{\un c\ov e\ov c\ov d\un a}-8G^{\un c\ov c\un a\ov d\ov e}\}+G^{\ov c\ov d}{}_{\ov e\un d}\{2F^{\ov a\un a\un d}D^{\ov b}F^{\ov e\un b\un c}-4F^{\ov b\un a\un d}D^{\ov a}F^{\ov e\un b\un c}+\tfrac{45}{16}F^{\un a\un b\un c}D^{\ov e}F^{\un d\ov a\ov b}\}+G^{\ov b}{}_{\un d}{}^{\ov c\un b}\{48G^{\un a\ov a\un c\ov d\un d}-40G^{\un a\ov a\un d\ov d\un c}+20G^{\un d\ov a\un a\ov d\un c}\}+G^{\ov c\un b\un a}{}_{\un d}\{8G^{\un d\ov b\ov a\ov d\un c}-16G^{\un c\ov d\un d\ov b\ov a}+8G^{\un d\ov d\un c\ov b\ov a}\}+\tilde G^{\ov b\un c\un b}{}_{\un d}\{4G^{\un d\ov d\ov c\ov a\un a}-8G^{\un a\ov a\un d\ov d\ov c}+4G^{\un d\ov a\un a\ov d\ov c}\}+D_{\un d}F_{\un e}{}^{\ov a\ov b}\{-F^{\ov d\un b\un c}\tilde G^{\ov c\un a\un d\un e}+6F^{\un a\un b\un c}G^{\ov c\un d\ov d\un e}\}+G^{\ov a\ov b}{}_{\ov e\un d}\{-7F^{\ov c\un b\un c}D^{\ov e}F^{\ov d\un a\un d}+4F^{\ov d\un c\un d}D^{\ov c}F^{\ov e\un a\un b}\}+G^{\ov c}{}_{\ov e}{}^{\ov a\un c}\{-16G^{\ov b\ov d\un a\ov e\un b}+16\tilde G^{\ov d\ov e\un b\ov b\un a}\}+G^{\ov d}{}_{\ov e}{}^{\ov a\un a}\{2F^{\ov b\un b}{}_{\un d}D^{\un d}F^{\un c\ov c\ov e}-16G^{\ov b\ov c\un b\ov e\un c}\}+G^{\ov a\un a\ov b}{}_{\un d}\{4G^{\un b\ov d\ov c\un d\un c}+12G^{\un c\ov c\un b\ov d\un d}\}+G^{\ov a}{}_{\un d}{}^{\ov b\un a}\{-4G^{\un b\ov d\ov c\un d\un c}-12G^{\un c\ov c\un b\ov d\un d}\}+G^{\ov b\un c\ov c}{}_{\un d}\{-32G^{\un a\ov a\un b\ov d\un d}+32G^{\un a\ov d\un d\ov a\un b}\}+G^{\ov b}{}_{\un d}{}^{\ov d\un c}\{-24G^{\un d\ov a\ov c\un a\un b}+12G^{\un d\ov c\un b\ov a\un a}\}+G^{\ov c\un b\ov d}{}_{\un d}\{10G^{\un a\ov b\ov a\un c\un d}-4G^{\un c\ov a\ov b\un a\un d}\}+G^{\ov a\un a\un c}{}_{\un d}\{6G^{\un d\ov d\ov c\ov b\un b}+6G^{\un d\ov b\un b\ov d\ov c}\}+G^{\ov a}{}_{\un d}{}^{\un a\un c}\{4G^{\un d\ov d\ov c\ov b\un b}+4G^{\un d\ov b\un b\ov d\ov c}\}+G^{\ov b\un b\un c}{}_{\un d}\{-6\tilde G^{\ov d\ov c\un d\ov a\un a}-6G^{\un a\ov a\un d\ov d\ov c}\}+G^{\ov c}{}_{\un d}{}^{\un a\un b}\{-4G^{\un d\ov b\ov a\ov d\un c}-4G^{\un d\ov d\un c\ov b\ov a}\}+\tilde G^{\ov a\un c\un a}{}_{\un d}\{8\tilde G^{\ov d\ov c\un b\ov b\un d}-8\tilde G^{\ov d\ov c\un d\ov b\un b}\}+\tilde G^{\ov c\un a\un b}{}_{\un d}\{-24G^{\ov d\ov a\un c\ov b\un d}-20\tilde G^{\ov b\ov a\un d\ov d\un c}\}-10F^{\un c\ov b\ov c}D_{\ov e}F^{\un a\un b}{}_{\un d}G^{\ov a\ov d\ov e\un d}+28F_{\un d}{}^{\ov b}{}_{\ov e}D^{\un a}F^{\un c\ov a\ov d}G^{\ov c\un b\ov e\un d}-\tfrac{7}{2}G^{\ov a\ov d}{}_{\ov e}{}^{\un a}G^{\ov e\ov b\un b\ov c\un c}-G^{\ov c\ov d\ov a\un a}G^{\ov b\un b\un c}+2G^{\ov c\ov d\ov b\un a}G^{\ov a\un b\un c}-8G^{\ov d}{}_{\ov e}{}^{\ov b\un c}\tilde G^{\ov e\ov c\un b\ov a\un a}+16G^{\ov a\ov d\un c\ov c}{}_{\un d}\tilde G^{\ov b\un d\un a\un b}+16G^{\ov b\ov d\un a\ov c}{}_{\un d}G^{\ov a\un c\un b\un d}-16G^{\ov b\ov d\un b\ov c}{}_{\un d}\tilde G^{\ov a\un d\un a\un c}+8G^{\ov b\ov d\un c\ov c}{}_{\un d}G^{\ov a\un a\un b\un d}-16\tilde G^{\ov a\ov b}{}_{\un d}{}^{\ov c\un c}G^{\ov d\un b\un a\un d}+8\tilde G^{\ov d\ov c\un b\ov a}{}_{\un d}\tilde G^{\ov b\un c\un a\un d}+8\tilde G^{\ov d\ov c}{}_{\un d}{}^{\ov b\un a}\tilde G^{\ov a\un c\un b\un d}+8G^{\ov a}{}_{\un d}{}^{\ov b\un c}G^{\un b\ov d\ov c\un a\un d}+24G^{\ov b}{}_{\un d}{}^{\ov c\un a}G^{\un d\ov d\un c\ov a\un b}+8G^{\ov c\un a\ov d}{}_{\un d}G^{\un d\ov b\un b\ov a\un c}+4G^{\ov b\un a\un c}{}_{\un d}G^{\un b\ov a\un d\ov d\ov c}-8G^{\ov c\un c\un a}{}_{\un d}G^{\un b\ov d\un d\ov b\ov a}+4G^{\ov d\un c\un b}{}_{\un d}G^{\un d\ov c\un a\ov b\ov a}+2\tilde G^{\ov c}{}_{\un d}{}^{\un a\un b}G^{\un c\ov d\un d\ov b\ov a}\big)+F^{\un a}{}_{\un c\un d}\big(F^{\un c}{}_{\un e\un f}\{F^{\un d\ov a\ov b}\big[\tfrac{9}{16}G^{\un e\un b\un f}-\tfrac{3}{16}G^{\un e\un f\un b}\big]+F^{\un b\ov a}{}_{\ov c}G^{\un e\ov b\un f\ov c\un d}-F^{\un b\un d}{}_{\un g}G^{\un e\ov a\un f\ov b\un g}+\tfrac{3}{2}F^{\un d\ov a}{}_{\ov c}G^{\un e\ov b\un f\ov c\un b}+F^{\un e\ov a}{}_{\ov c}G^{\un d\ov c\un b\ov b\un f}-F^{\un e\ov b}{}_{\ov c}G^{\un d\ov a\un b\ov c\un f}-16F^{\un f\ov a}{}_{\ov c}G^{\un d\ov b\un b\ov c\un e}+D^{\un e}F^{\un b\un f}{}_{\un g}G^{\ov a\un d\ov b\un g}+\tfrac{1}{2}D^{\un e}F^{\un f\ov a\ov b}G^{\un b\un d}+\tfrac{1}{2}D^{\un e}F^{\un f\ov a}{}_{\ov c}G^{\ov b\un b\ov c\un d}-D^{\un f}F^{\un b\ov a\ov b}G^{\un d\un e}\}+F_{\un e}{}^{\ov b}{}_{\ov c}\{F^{\un b\ov a}{}_{\ov d}\big[-3G^{\un c\ov c\ov d\un d\un e}-3G^{\un c\ov d\un d\ov c\un e}\big]-F^{\un b\un c}{}_{\un f}G^{\un d\ov a\un e\ov c\un f}+F^{\un b\un d}{}_{\un f}G^{\un c\ov a\ov c\un f\un e}-F^{\un b\un e}{}_{\un f}G^{\un c\ov a\ov c\un d\un f}-F^{\un e\ov a}{}_{\ov d}G^{\un c\ov c\ov d\un d\un b}-\tfrac{1}{2}D^{\un c}F^{\un b\un d}{}_{\un f}G^{\ov a\un f\ov c\un e}+D^{\un c}F^{\un d\ov a}{}_{\ov d}G^{\ov c\un e\ov d\un b}\}+F_{\ov c}{}^{\un b}{}_{\un e}\{F^{\ov c\un e}{}_{\un f}\big[G^{\un c\ov a\un d\ov b\un f}-G^{\un c\ov b\un d\ov a\un f}\big]-D^{\un c}F^{\un d\ov c}{}_{\ov d}G^{\ov a\ov b\ov d\un e}-\tfrac{1}{2}D^{\un c}F^{\un d\un e}{}_{\un f}G^{\ov a\ov b\ov c\un f}+D^{\un c}F_{\un f}{}^{\ov a\ov b}G^{\ov c\un e\un d\un f}-4D_{\un f}F^{\ov c\un c\un e}G^{\ov a\un d\ov b\un f}\}+F_{\un e}{}^{\ov a\ov b}\{-\tfrac{3}{16}F^{\un b\un e}{}_{\un f}G^{\un c\un d\un f}+\tfrac{1}{2}F^{\un b}{}_{\ov c\ov d}G^{\un c\ov d\un d\ov c\un e}-2F^{\un d\un e}{}_{\un f}G^{\un c\un b\un f}+\tfrac{1}{2}D^{\un c}F^{\un b\un d}{}_{\un f}G^{\un e\un f}-D_{\un f}F^{\un b\un c\un e}G^{\un d\un f}\}+G^{\ov b}{}_{\un e\ov c\un f}\{\tfrac{3}{2}F^{\un b\ov a\ov c}D^{\un c}F^{\un d\un e\un f}-16F^{\un b\un c\un e}D^{\un d}F^{\un f\ov a\ov c}-2F^{\un b\un e\un f}D^{\un c}F^{\un d\ov a\ov c}-F^{\un e\ov a\ov c}D^{\un c}F^{\un b\un d\un f}+2F^{\un f\ov a\ov c}D^{\un c}F^{\un b\un d\un e}\}+G^{\un b}{}_{\un e}\{-\tfrac{1}{2}G^{\un c\ov a\ov b\un d\un e}+\tfrac{1}{2}G^{\un c\ov a\un d\ov b\un e}-\tfrac{1}{2}G^{\un c\ov b\un d\ov a\un e}-\tfrac{35}{8}G^{\un c\ov b\un e\ov a\un d}\}+G^{\un d}{}_{\un e}\{-\tfrac{9}{8}G^{\un c\ov b\ov a\un b\un e}-\tfrac{3}{4}G^{\un c\ov a\un b\ov b\un e}+\tfrac{9}{8}G^{\un c\ov a\un e\ov b\un b}-\tfrac{29}{8}G^{\un c\ov b\un b\ov a\un e}\}+G_{\ov c\ov d}{}^{\ov b\un b}\{20G^{\ov a\ov d\un d\ov c\un c}-8\tilde G^{\ov d\ov c\un c\ov a\un d}+\tfrac{1}{2}G^{\un c\ov a\un d\ov d\ov c}\}+G^{\ov b\un b}{}_{\ov c\un e}\{-2G^{\un c\ov a\ov c\un d\un e}+2G^{\un c\ov a\un d\ov c\un e}-G^{\un c\ov a\un e\ov c\un d}\}+G_{\ov c\un e}{}^{\un b\un d}\{8G^{\un c\ov b\ov a\ov c\un e}+8G^{\un c\ov c\un e\ov b\ov a}-16G^{\un e\ov c\un c\ov b\ov a}\}+F^{\un b\un d}{}_{\un e}\{2D^{\un c}F_{\un f}{}^{\ov a\ov b}G^{\un e\un f}-D^{\un c}F_{\un f}{}^{\ov b}{}_{\ov c}G^{\ov a\un e\ov c\un f}\}+F^{\un b}{}_{\un e\un f}\{2F^{\un f\ov a}{}_{\ov c}G^{\un c\ov c\un d\ov b\un e}+D^{\un c}F^{\un d\un e}{}_{\un g}G^{\ov a\un g\ov b\un f}\}+F^{\un c\ov a\ov b}\{-8D^{\un b}F_{\un e\ov c\ov d}G^{\ov c\un d\ov d\un e}-4D^{\un d}F_{\un e\ov c\ov d}G^{\ov c\un b\ov d\un e}\}+F^{\un d\ov a\ov b}D_{\un e}F_{\ov c}{}^{\un c}{}_{\un f}\big[2G^{\ov c\un e\un b\un f}-2G^{\ov c\un f\un b\un e}\big]+F^{\un d}{}_{\un e\un f}\{-F^{\un f\ov a}{}_{\ov c}G^{\un c\ov b\ov c\un e\un b}+D^{\un c}F^{\un b\un e}{}_{\un g}G^{\ov a\un f\ov b\un g}\}+G^{\ov b}{}_{\un e\ov c}{}^{\un b}\{-G^{\un c\ov c\ov a\un d\un e}-2G^{\un c\ov a\un d\ov c\un e}\}+G^{\ov a\un d}{}_{\un e}\{-8G^{\ov b\un b\un c\un e}+8\tilde G^{\ov b\un e\un b\un c}\}+\tilde G_{\ov c}{}^{\un b\un d}{}_{\un e}\{G^{\un c\ov a\ov b\ov c\un e}+G^{\un c\ov c\un e\ov a\ov b}\}+G^{\un c\un d}{}_{\un e}\{-\tfrac{3}{8}G^{\ov a\un b\ov b\un e}+\tfrac{3}{8}G^{\ov a\un e\ov b\un b}\}-16F^{\un b\ov b}{}_{\ov c}D^{\un d}F_{\un e}{}^{\ov a}{}_{\ov d}G^{\ov c\un c\ov d\un e}-15F^{\un d\ov b}{}_{\ov c}D^{\un c}F_{\un e}{}^{\ov a}{}_{\ov d}G^{\ov c\un b\ov d\un e}+2G^{\ov a\ov b}{}_{\ov c}{}^{\un b}G^{\ov c\un c\un d}-G_{\ov c\ov d}{}^{\ov a\un b}G^{\un c\ov b\un d\ov d\ov c}-8G_{\ov c}{}^{\ov b}{}_{\un e}{}^{\ov a\un d}G^{\ov c\un b\un c\un e}+2G^{\ov a\un b}{}_{\ov c\un e}G^{\un c\ov c\un d\ov b\un e}+\tfrac{29}{8}G^{\ov a\un d\ov b}{}_{\un e}G^{\un c\un e\un b}+2G^{\ov a}{}_{\un e\ov c}{}^{\un b}G^{\un c\ov b\un d\ov c\un e}+17G^{\ov a}{}_{\un e\ov c}{}^{\un d}G^{\un c\ov b\un b\ov c\un e}+2G^{\ov b}{}_{\un e\ov c}{}^{\un d}G^{\un c\ov c\un e\ov a\un b}-8G^{\ov a\un c}{}_{\un e}G^{\ov b\un d\un b\un e}+8G^{\ov b\un d}{}_{\un e}G^{\ov a\un c\un b\un e}\big)+F_{\un c}{}^{\ov b}{}_{\ov c}\big(F^{\un a\un b}{}_{\un d}\{F^{\un d}{}_{\un e\un f}\big[-2G^{\un e\ov a\ov c\un f\un c}+2G^{\un e\ov a\un f\ov c\un c}\big]+F_{\un e}{}^{\ov a}{}_{\ov d}\big[-48G^{\un c\ov c\un e\ov d\un d}-\tfrac{33}{2}G^{\un d\ov c\un c\ov d\un e}\big]+G^{\un d}{}_{\un e}\big[8D^{\un c}F^{\un e\ov a\ov c}-4D^{\un e}F^{\un c\ov a\ov c}\big]-3D_{\ov d}F^{\un c\un d}{}_{\un e}G^{\ov a\ov c\ov d\un e}\}+F_{\ov d}{}^{\un b}{}_{\un d}\{D_{\un e}F^{\un c\ov a\ov c}\big[-12G^{\ov d\un e\un a\un d}+12\tilde G^{\ov d\un a\un d\un e}\big]+G^{\ov c}{}_{\ov e}{}^{\ov d\un d}\big[-40D^{\un a}F^{\un c\ov a\ov e}+16D^{\un c}F^{\un a\ov a\ov e}\big]-12F^{\un a\ov a}{}_{\ov e}G^{\un c\ov d\un d\ov c\ov e}-24D^{\un c}F_{\un e}{}^{\ov a\ov c}\tilde G^{\ov d\un a\un d\un e}\}+G^{\ov c\un c}{}_{\ov d\un d}\{-8F_{\un e}{}^{\ov a\ov d}D^{\un b}F^{\un a\un d\un e}-40G^{\un a\ov a\un d\ov d\un b}-8G^{\un b\ov a\un a\ov d\un d}-8G^{\un b\ov a\un d\ov d\un a}+12G^{\un d\ov a\un a\ov d\un b}-28G^{\un d\ov d\un b\ov a\un a}\}+\tilde G_{\ov d}{}^{\un a\un b}{}_{\un d}\{-4F^{\ov d\un d}{}_{\un e}D^{\un e}F^{\un c\ov a\ov c}-27G^{\ov d\ov a\un c\ov c\un d}+27G^{\ov d\ov a\un d\ov c\un c}-16\tilde G^{\ov c\ov a\un d\ov d\un c}-24G^{\un c\ov c\ov a\ov d\un d}-16G^{\un c\ov d\un d\ov c\ov a}\}+G^{\un b}{}_{\un d}\{-8G^{\un a\ov c\ov a\un c\un d}+4G^{\un a\ov a\un d\ov c\un c}-4G^{\un a\ov c\un c\ov a\un d}+8G^{\un c\ov c\un a\ov a\un d}-2G^{\un d\ov a\un a\ov c\un c}\}+G^{\un c}{}_{\un d}\{-8G^{\un a\ov c\ov a\un d\un b}+8G^{\un d\ov a\ov c\un a\un b}+4G^{\un a\ov a\un b\ov c\un d}-4G^{\un a\ov c\un d\ov a\un b}+2G^{\un b\ov c\un d\ov a\un a}\}+G_{\ov d\un d}{}^{\un b\un c}\{-24G^{\ov d\ov c\un d\ov a\un a}-24G^{\un a\ov c\ov a\ov d\un d}-16G^{\un a\ov d\un d\ov c\ov a}+8G^{\un d\ov d\un a\ov c\ov a}\}+G_{\ov d\ov e}{}^{\ov a\un a}\{-4\tilde G^{\ov e\ov d\un b\ov c\un c}+2G^{\un b\ov e\ov d\ov c\un c}+2G^{\un b\ov c\un c\ov e\ov d}\}+G_{\ov d}{}^{\un b\un a}{}_{\un d}\{-4F^{\ov d\un d}{}_{\un e}D^{\un e}F^{\un c\ov a\ov c}-24G^{\ov d\ov a\un c\ov c\un d}+16\tilde G^{\ov a\ov c\un d\ov d\un c}\}+G^{\un a}{}_{\un d}\{2G^{\un b\ov c\un c\ov a\un d}+8G^{\un c\ov c\un d\ov a\un b}+4G^{\un d\ov a\un b\ov c\un c}\}+D_{\ov d}F^{\un c\ov a\ov c}\{20F^{\un b}{}_{\un d\un e}G^{\ov d\un d\un a\un e}-\tfrac{3}{8}F^{\un b}{}_{\ov e\ov f}G^{\ov e\ov f\ov d\un a}\}+G^{\ov c}{}_{\ov d\ov e}{}^{\un b}\{-7G^{\ov e\ov a\un a\ov d\un c}+7G^{\ov e\ov d\un c\ov a\un a}\}+G_{\ov d}{}^{\un b\un c}{}_{\un d}\{-24G^{\ov d\ov c\un d\ov a\un a}-16G^{\un a\ov d\un d\ov c\ov a}\}+G_{\ov d}{}^{\un c\un b}{}_{\un d}\{16G^{\un a\ov d\un d\ov c\ov a}-16G^{\un d\ov d\un a\ov c\ov a}\}+\tilde G_{\ov d\un d}{}^{\un a\un b}\{-10G^{\ov d\ov a\un d\ov c\un c}+4G^{\un c\ov d\un d\ov c\ov a}\}+\tilde G_{\ov d\un d}{}^{\un b\un c}\{-12G^{\un a\ov c\ov a\ov d\un d}+4G^{\un d\ov d\un a\ov c\ov a}\}-8F_{\ov d\un d\un e}D^{\un a}F^{\un b\un c\un e}G^{\ov a\ov c\ov d\un d}-\tfrac{3}{8}G^{\ov a\ov c}{}_{\ov d}{}^{\un c}G^{\ov d\un b\un a}-8G_{\ov d\ov e}{}^{\ov c\un c}G^{\ov a\ov e\un a\ov d\un b}+24G_{\ov d}{}^{\ov c}{}_{\un d}{}^{\ov a\un b}G^{\ov d\un d\un a\un c}+12G_{\ov d}{}^{\ov c}{}_{\un d}{}^{\ov a\un c}G^{\ov d\un d\un a\un b}+8G^{\ov a\un a}{}_{\ov d\un d}G^{\un c\ov d\un b\ov c\un d}+32G^{\ov a\un c}{}_{\ov d\un d}G^{\un d\ov c\ov d\un b\un a}-16G^{\ov a}{}_{\un d\ov d}{}^{\un c}G^{\un b\ov c\ov d\un a\un d}-48G^{\ov c\un b}{}_{\ov d\un d}G^{\un d\ov a\ov d\un a\un c}-32G^{\ov c}{}_{\un d\ov d}{}^{\un c}G^{\un d\ov a\ov d\un a\un b}+4G^{\ov a\un a}{}_{\un d}G^{\ov c\un c\un b\un d}\big)+G_{\ov c\un c}{}^{\un a}{}_{\un d}\big(F^{\un c\un d}{}_{\un e}\{24F^{\un b\un e}{}_{\un f}D^{\ov c}F^{\un f\ov a\ov b}+4F_{\un f}{}^{\ov a\ov b}D^{\ov c}F^{\un b\un e\un f}-24G^{\ov c\ov a\un b\ov b\un e}+24G^{\ov c\ov a\un e\ov b\un b}+4G^{\ov c\ov b\un b\ov a\un e}-24G^{\ov c\ov b\un e\ov a\un b}-16G^{\un b\ov c\un e\ov b\ov a}+8G^{\un e\ov c\un b\ov b\ov a}\}+F^{\un c\ov a}{}_{\ov d}\{24G^{\ov c\ov b\un b\ov d\un d}-24G^{\ov c\ov b\un d\ov d\un b}-24G^{\ov c\ov d\un b\ov b\un d}+24G^{\ov c\ov d\un d\ov b\un b}-16\tilde G^{\ov b\ov d\un d\ov c\un b}\}+F^{\un b\ov a}{}_{\ov d}\{24G^{\ov c\ov d\un d\ov b\un c}+24\tilde G^{\ov b\ov d\un c\ov c\un d}-12\tilde G^{\ov b\ov d\un d\ov c\un c}\}+F^{\un c\ov a\ov b}\{-14F_{\ov d}{}^{\un d}{}_{\un e}D^{\ov d}F^{\ov c\un b\un e}+4G^{\ov c\un b\un d}+4G^{\ov c\un d\un b}\}+F^{\un b\ov b}{}_{\ov d}\{24\tilde G^{\ov d\ov a\un c\ov c\un d}-12\tilde G^{\ov d\ov a\un d\ov c\un c}\}+F^{\un c}{}_{\un e\un f}\{-F^{\ov c\un b\un d}D^{\un e}F^{\un f\ov a\ov b}+16F^{\un b\un d\un e}D^{\ov c}F^{\un f\ov a\ov b}\}+F^{\un d\ov a\ov b}\{-12F_{\ov d}{}^{\un b}{}_{\un e}D^{\un c}F^{\un e\ov c\ov d}-2G^{\ov c\un c\un b}\}+F_{\ov d}{}^{\un b\un c}\{-8F_{\un e}{}^{\ov a\ov b}D^{\ov c}F^{\ov d\un d\un e}+8G^{\ov c\ov b\ov a\ov d\un d}\}+F_{\ov d}{}^{\un d}{}_{\un e}\{7F^{\ov c\un b\un c}D^{\ov d}F^{\un e\ov a\ov b}-8F^{\ov d\un b\un e}D^{\ov c}F^{\un c\ov a\ov b}\}+D^{\ov c}F^{\un d\ov a}{}_{\ov d}\{-24G^{\ov b\un b\ov d\un c}+24G^{\ov b\un c\ov d\un b}\}+D_{\un e}F^{\un b\ov a\ov b}\{-2G^{\ov c\un c\un d\un e}+4\tilde G^{\ov c\un e\un c\un d}\}+G^{\ov a\ov b}{}_{\ov d}{}^{\un d}\{-8D^{\un b}F^{\un c\ov c\ov d}+16D^{\un c}F^{\un b\ov c\ov d}\}-24F^{\ov c\un c}{}_{\un e}G^{\un b\ov b\un d\ov a\un e}-8F^{\un b\ov b\ov c}G^{\ov a\un c\un d}-16F^{\un b\un c}{}_{\un e}\tilde G^{\ov a\ov b\un d\ov c\un e}-8F^{\un d\ov a}{}_{\ov d}\tilde G^{\ov b\ov d\un b\ov c\un c}+2D^{\ov c}F^{\un b\ov a\ov b}G^{\un c\un d}-4D^{\ov c}F^{\un d\ov a\ov b}G^{\un b\un c}-24D^{\un b}F_{\un e}{}^{\ov a\ov b}\tilde G^{\ov c\un e\un c\un d}+6D^{\un d}F^{\un b\ov b}{}_{\ov d}G^{\ov a\ov d\ov c\un c}+4D^{\un d}F^{\un c\ov c}{}_{\ov d}G^{\ov a\ov b\ov d\un b}\big)+F_{\ov c\un c\un d}\big(G^{\ov b}{}_{\ov d}{}^{\ov c\un c}\{-8G^{\un a\ov d\un b\ov a\un d}-10G^{\un d\ov a\un a\ov d\un b}-4G^{\un d\ov d\un a\ov a\un b}+2G^{\un d\ov d\un b\ov a\un a}\}+F_{\un e}{}^{\ov a\ov b}\{-\tfrac{3}{2}D^{\ov c}F_{\ov d}{}^{\un b\un c}\tilde G^{\ov d\un d\un a\un e}-2D_{\un f}F^{\un a\un c\un e}G^{\ov c\un d\un b\un f}+\tfrac{1}{2}D_{\un f}F^{\un b\un c\un e}\tilde G^{\ov c\un a\un d\un f}\}+G^{\ov a\ov b}{}_{\ov d}{}^{\un d}\{-2F^{\ov c\un c}{}_{\un e}D^{\ov d}F^{\un a\un b\un e}-\tfrac{3}{2}F^{\ov d\un c}{}_{\un e}D^{\ov c}F^{\un a\un b\un e}-\tfrac{3}{2}F^{\un a\un b}{}_{\un e}D^{\ov c}F^{\ov d\un c\un e}\}+G^{\un d\ov b}{}_{\un e}{}^{\ov a\un c}\{-16G^{\ov c\un a\un b\un e}+16G^{\ov c\un b\un a\un e}-16\tilde G^{\ov c\un b\un a\un e}\}+F^{\ov c\un b\un c}\{-10D_{\ov d}F^{\un a\ov a}{}_{\ov e}G^{\ov b\ov e\ov d\un d}+20D_{\ov d}F^{\un a\ov b}{}_{\ov e}G^{\ov a\ov e\ov d\un d}\}+F^{\un b}{}_{\ov d\ov e}\{16F^{\un d\ov a\ov c}G^{\ov b\ov e\un a\ov d\un c}-D^{\un d}F^{\un a\ov a\ov b}G^{\ov d\ov e\ov c\un c}\}+F_{\un e}{}^{\ov a}{}_{\ov d}D^{\un c}F^{\un e\ov b\ov d}\big[-4G^{\ov c\un b\un a\un d}-4\tilde G^{\ov c\un a\un b\un d}\big]+D^{\ov c}F_{\ov d}{}^{\un b\un c}\{-10F^{\un a\ov a}{}_{\ov e}G^{\ov b\ov e\ov d\un d}+10F^{\un a\ov b}{}_{\ov e}G^{\ov a\ov e\ov d\un d}\}+G^{\ov c\ov a\ov b}{}_{\ov d}{}^{\un c}\{14G^{\ov d\un b\un a\un d}-\tfrac{3}{2}\tilde G^{\ov d\un d\un a\un b}\}+G_{\ov d}{}^{\ov a\ov b\ov c\un c}\{16G^{\ov d\un b\un a\un d}-2\tilde G^{\ov d\un d\un a\un b}\}+G^{\ov a\ov b\ov c\un c}\{2G^{\un a\un b\un d}-\tfrac{3}{4}G^{\un d\un b\un a}\}+7F^{\un b\ov b}{}_{\ov d}D^{\un d}F^{\un a\ov a}{}_{\ov e}G^{\ov d\ov e\ov c\un c}+2G^{\ov a\ov b\ov c\un b}G^{\un d\un a\un c}-4G^{\ov a}{}_{\ov d}{}^{\ov c\un c}G^{\un d\ov b\ov d\un b\un a}-12G^{\ov b\un a}{}_{\ov d}{}^{\un c}G^{\un b\ov c\un d\ov d\ov a}-24G^{\ov b\un b}{}_{\ov d}{}^{\un c}G^{\un d\ov c\un a\ov d\ov a}-24G^{\ov c\un b\un d}{}_{\un e}G^{\un a\ov a\un e\ov b\un c}+4G^{\ov c\un d\un b}{}_{\un e}G^{\un c\ov a\un a\ov b\un e}-4\tilde G^{\ov c\un c\un b}{}_{\un e}G^{\un d\ov a\un a\ov b\un e}+2G^{\un d\ov c\un b\ov b\ov a}G^{\un a\un c}\big)+F^{\un a\un b}{}_{\un c}\big(F_{\un d}{}^{\ov a}{}_{\ov c}\{D_{\un e}F^{\un d\ov c}{}_{\ov d}\big[-56G^{\ov b\un c\ov d\un e}+8G^{\ov b\un e\ov d\un c}\big]+G^{\ov c\un c}{}_{\ov d\un e}\big[-24D^{\un d}F^{\un e\ov b\ov d}+32D^{\un e}F^{\un d\ov b\ov d}\big]+\tfrac{63}{2}D^{\un c}F_{\un e}{}^{\ov b}{}_{\ov d}G^{\ov c\un d\ov d\un e}+16D_{\un e}F^{\un c\un d}{}_{\un f}G^{\ov b\un e\ov c\un f}\}+G_{\ov c\un d}{}^{\un c}{}_{\un e}\{-4F^{\un d\un e}{}_{\un f}D^{\ov c}F^{\un f\ov a\ov b}-2\tilde G^{\ov a\ov b\un e\ov c\un d}-2G^{\un e\ov b\ov a\ov c\un d}-2G^{\un e\ov c\un d\ov b\ov a}\}+G^{\ov a}{}_{\ov c\ov d\un d}\{-30G^{\ov d\ov b\un d\ov c\un c}+30G^{\ov d\ov c\un d\ov b\un c}-16G^{\un c\ov b\ov c\ov d\un d}\}+G^{\ov b}{}_{\ov c\ov d\un d}\{24\tilde G^{\ov c\ov a\un c\ov d\un d}-12G^{\un c\ov d\un d\ov c\ov a}+24G^{\un d\ov d\un c\ov c\ov a}\}+\tilde G_{\ov c}{}^{\un c}{}_{\un d\un e}\{14G^{\ov c\ov a\un d\ov b\un e}-\tfrac{1}{2}G^{\un d\ov a\ov b\ov c\un e}-\tfrac{1}{2}G^{\un d\ov c\un e\ov a\ov b}\}+F^{\un c\ov a}{}_{\ov c}D_{\un d}F_{\un e}{}^{\ov b}{}_{\ov d}\big[8G^{\ov c\un d\ov d\un e}-32G^{\ov c\un e\ov d\un d}\big]+D_{\un d}F_{\un e}{}^{\ov a\ov b}\{-\tfrac{9}{16}F^{\un c\un d}{}_{\un f}G^{\un e\un f}-\tfrac{3}{16}F^{\un d\un e}{}_{\un f}G^{\un c\un f}\}+G^{\ov a\ov b}{}_{\ov c\un d}\{-\tfrac{39}{16}G^{\ov c\un c\un d}+\tfrac{45}{16}G^{\ov c\un d\un c}\}+G_{\ov c\ov d}{}^{\ov b}{}_{\un d}\{-4G^{\un c\ov a\un d\ov d\ov c}+8G^{\un d\ov a\un c\ov d\ov c}\}+G^{\ov a}{}_{\un d\ov c\un e}\{-16G^{\un c\ov c\un e\ov b\un d}+16G^{\un d\ov b\un e\ov c\un c}\}+G^{\ov b}{}_{\un d\ov c\un e}\{-16G^{\un c\ov a\un d\ov c\un e}+32G^{\un c\ov a\un e\ov c\un d}\}+24G_{\ov c}{}^{\ov b}{}_{\un d}{}^{\ov a}{}_{\un e}G^{\ov c\un c\un d\un e}-8G^{\ov a}{}_{\un d\un e}G^{\ov b\un c\un d\un e}+G_{\un d}{}^{\ov a\ov b}{}_{\un e}{}^{\un c}G^{\un d\un e}\big)+G_{\ov c\ov d\ov e\un c}\big(F^{\un b\ov c\ov d}\{\tfrac{13}{16}F_{\un d}{}^{\ov a\ov b}D^{\ov e}F^{\un a\un c\un d}+\tfrac{3}{4}G^{\ov e\ov b\un a\ov a\un c}+2\tilde G^{\ov b\ov a\un a\ov e\un c}-4G^{\un a\ov b\ov a\ov e\un c}-2G^{\un a\ov e\un c\ov b\ov a}\}+F^{\un b\ov b\ov c}\{\tfrac{7}{2}G^{\ov e\ov a\un a\ov d\un c}-37G^{\ov e\ov a\un c\ov d\un a}+26G^{\ov e\ov d\un c\ov a\un a}+28G^{\un a\ov d\ov a\ov e\un c}\}+F^{\ov a\un a\un c}\{-2G^{\ov b\ov d\ov c\ov e\un b}-2G^{\ov e\ov d\ov c\ov b\un b}\}+F^{\ov b\un a\un c}\{4G^{\ov a\ov d\ov c\ov e\un b}+4G^{\ov e\ov d\ov c\ov a\un b}\}+F^{\un a\ov a\ov d}\{-18\tilde G^{\ov b\ov c\un b\ov e\un c}+16G^{\un b\ov e\un c\ov b\ov c}\}+F^{\un a\ov b\ov c}\{30G^{\ov e\ov a\un c\ov d\un b}-16G^{\un b\ov d\ov a\ov e\un c}\}+G^{\ov b\ov c\ov e\un c}\{-16D^{\un a}F^{\un b\ov a\ov d}+4D^{\un b}F^{\un a\ov a\ov d}\}+\tfrac{29}{8}F^{\un a\ov c\ov d}G^{\ov e\ov b\un c\ov a\un b}+16F^{\un c\ov a\ov b}G^{\un b\ov c\un a\ov d\ov e}-8F^{\un c\ov a\ov e}\tilde G^{\ov d\ov c\un b\ov b\un a}-6D^{\ov a}F^{\un a\ov c\ov d}G^{\ov b\un b\ov e\un c}+8D^{\ov a}F^{\un c\ov c\ov d}G^{\ov b\un a\ov e\un b}+7D^{\ov e}F^{\ov c\un a\un c}G^{\ov a\ov b\ov d\un b}+4D^{\un a}F^{\un b\ov a\ov e}G^{\ov c\ov d\ov b\un c}+6D^{\un a}F^{\un c\ov a\ov e}G^{\ov c\ov d\ov b\un b}+3D^{\un c}F^{\un b\ov a\ov b}G^{\ov c\ov d\ov e\un a}-6D^{\un c}F^{\un b\ov b\ov e}G^{\ov c\ov d\ov a\un a}\big)+\tilde G_{\ov c}{}^{\un a}{}_{\un c\un d}\big(D^{\un c}F_{\un e}{}^{\ov a\ov b}\{2G^{\ov c\un b\un d\un e}-\tilde G^{\ov c\un b\un d\un e}-\tilde G^{\ov c\un d\un b\un e}-\tilde G^{\ov c\un e\un b\un d}\}+F^{\un b\ov a}{}_{\ov d}\{-41G^{\ov c\ov d\un c\ov b\un d}-2G^{\un c\ov b\ov d\ov c\un d}-2G^{\un c\ov c\un d\ov b\ov d}\}+F^{\un b\ov b}{}_{\ov d}\{34G^{\ov c\ov a\un d\ov d\un c}-2G^{\un c\ov d\ov a\ov c\un d}-2G^{\un c\ov c\un d\ov d\ov a}\}+F^{\un b\un d}{}_{\un e}\{-27G^{\ov c\ov a\un c\ov b\un e}+G^{\un c\ov c\un e\ov a\ov b}\}+F^{\un d\ov a}{}_{\ov d}\{-20G^{\ov c\ov b\un b\ov d\un c}+27G^{\ov c\ov d\un b\ov b\un c}\}+F_{\un e}{}^{\ov a\ov b}\{-F^{\ov c\un b}{}_{\un f}D^{\un c}F^{\un d\un e\un f}-\tfrac{1}{2}F^{\un b\un e}{}_{\un f}D^{\un c}F^{\ov c\un d\un f}\}-\tfrac{1}{2}F^{\ov c\un b\un d}F^{\un c}{}_{\un e\un f}D^{\un e}F^{\un f\ov a\ov b}+2F^{\un b\ov c}{}_{\ov d}G^{\un c\ov d\un d\ov a\ov b}+27F^{\un b\un c}{}_{\un e}G^{\ov c\ov b\un e\ov a\un d}+19F_{\ov d}{}^{\un b\un d}G^{\ov c\ov a\ov b\ov d\un c}+11D^{\ov c}F^{\un b\un c}{}_{\un e}G^{\ov a\un d\ov b\un e}-27D^{\ov c}F^{\un c\ov a}{}_{\ov d}G^{\ov b\un d\ov d\un b}-\tfrac{11}{2}D^{\ov c}F^{\un d\ov a\ov b}G^{\un b\un c}-11D^{\ov c}F_{\ov d}{}^{\un b\un c}G^{\ov a\ov b\ov d\un d}-D^{\un c}F^{\un d\ov c}{}_{\ov d}G^{\ov a\ov b\ov d\un b}+16D_{\un e}F^{\un c\ov a\ov b}G^{\ov c\un d\un b\un e}\big)+G_{\ov c\un c\ov d\un d}\big(F^{\un b\ov b\ov d}\{-40G^{\un c\ov a\ov c\un d\un a}+8G^{\un d\ov a\ov c\un a\un c}+8G^{\un d\ov a\un c\ov c\un a}\}+F^{\un b\ov c\ov d}\{-16G^{\un a\ov a\un c\ov b\un d}-8G^{\un d\ov a\un c\ov b\un a}\}+D^{\un b}F^{\un c\ov c\ov d}\{10G^{\ov a\un a\ov b\un d}-10G^{\ov a\un d\ov b\un a}\}+8F^{\ov a\un a\un d}G^{\un b\ov d\ov c\ov b\un c}-8F^{\ov b\un a\un d}G^{\un b\ov a\un c\ov d\ov c}+12F^{\ov b\un b\un d}G^{\un a\ov a\un c\ov d\ov c}+8F^{\un a\ov c\ov d}G^{\un d\ov a\un c\ov b\un b}+32F^{\un c\ov a\ov d}G^{\un b\ov b\ov c\un a\un d}-56F^{\un d\ov a\ov d}G^{\un c\ov b\ov c\un a\un b}+12D^{\ov a}F^{\un a\ov c\ov d}G^{\ov b\un b\un c\un d}-4D^{\ov a}F^{\un b\ov c\ov d}\tilde G^{\ov b\un a\un c\un d}-4D^{\ov a}F^{\un b\un c\un d}G^{\ov c\ov d\ov b\un a}+16D^{\ov a}F^{\un d\ov c\ov d}G^{\ov b\un a\un b\un c}-16D^{\ov b}F^{\un a\ov c\ov d}\tilde G^{\ov a\un c\un b\un d}+2D^{\ov b}F^{\un b\ov c\ov d}\tilde G^{\ov a\un a\un c\un d}+2D^{\ov b}F^{\un b\un c\un d}G^{\ov c\ov d\ov a\un a}+56D^{\un a}F^{\un d\ov a\ov d}G^{\ov b\un c\ov c\un b}-8D^{\un b}F^{\un d\ov a\ov d}G^{\ov b\un c\ov c\un a}+48D^{\un d}F^{\un a\ov a\ov d}G^{\ov b\un b\ov c\un c}+8D^{\un d}F^{\un c\ov a\ov c}G^{\ov b\un a\ov d\un b}\big)+G^{\ov a}{}_{\ov c\ov d\un c}\big(F^{\un a\ov c}{}_{\ov e}\{-7G^{\ov d\ov b\un b\ov e\un c}+22G^{\ov d\ov b\un c\ov e\un b}+14G^{\ov d\ov e\un b\ov b\un c}-37G^{\ov d\ov e\un c\ov b\un b}\}+F^{\un a\ov b\ov c}\{-16F_{\ov e}{}^{\un b}{}_{\un d}D^{\un d}F^{\un c\ov d\ov e}-\tfrac{23}{8}G^{\ov d\un b\un c}+\tfrac{29}{8}G^{\ov d\un c\un b}\}+F^{\un b\ov b}{}_{\ov e}\{-12\tilde G^{\ov e\ov c\un a\ov d\un c}+8G^{\un a\ov d\un c\ov e\ov c}\}+D^{\ov d}F^{\un a\un c}{}_{\un d}\{-\tfrac{3}{2}G^{\ov b\un b\ov c\un d}+3G^{\ov b\un d\ov c\un b}\}+D^{\ov d}F^{\un c\ov c}{}_{\ov e}\{-30G^{\ov b\un a\ov e\un b}+15G^{\ov b\un b\ov e\un a}\}+24F^{\un a\ov b}{}_{\ov e}\tilde G^{\ov e\ov c\un b\ov d\un c}+7D^{\ov d}F^{\un a\ov c}{}_{\ov e}G^{\ov b\un b\ov e\un c}+\tfrac{17}{2}D^{\ov d}F^{\un b\un c}{}_{\un d}G^{\ov b\un d\ov c\un a}-\tfrac{7}{2}D^{\ov d}F^{\un c\ov b\ov c}G^{\un a\un b}-8D^{\un a}F_{\un d}{}^{\ov b\ov c}\tilde G^{\ov d\un c\un b\un d}+12D_{\un d}F^{\un a\ov b\ov c}G^{\ov d\un c\un b\un d}\big)+F_{\un c}{}^{\ov a}{}_{\ov c}\big(\tilde G_{\ov d}{}^{\un a\un b}{}_{\un d}\{-34G^{\ov d\ov b\un d\ov c\un c}+27G^{\ov d\ov c\un d\ov b\un c}-40\tilde G^{\ov b\ov c\un d\ov d\un c}-24G^{\un c\ov b\ov c\ov d\un d}-16G^{\un c\ov d\un d\ov b\ov c}+16G^{\un d\ov d\un c\ov b\ov c}\}+G_{\ov d\ov e}{}^{\ov b\un a}\{-16G^{\ov c\ov e\un c\ov d\un b}+8\tilde G^{\ov e\ov d\un b\ov c\un c}\}+G^{\ov b\un a\ov c}{}_{\un d}\{-4G^{\un b\un c\un d}-8G^{\un d\un b\un c}\}+\tilde G_{\ov d\un d}{}^{\un a\un c}\{\tfrac{17}{2}G^{\ov d\ov b\un d\ov c\un b}-4\tilde G^{\ov b\ov c\un b\ov d\un d}\}-\tfrac{3}{8}F^{\un b}{}_{\ov d\ov e}D_{\ov f}F^{\un c\ov b\ov c}G^{\ov d\ov e\ov f\un a}+24G_{\ov d}{}^{\ov c\un c\ov b}{}_{\un d}G^{\ov d\un a\un b\un d}-8G^{\ov b\un a}{}_{\un d}G^{\ov c\un c\un b\un d}+8G^{\ov b\un b}{}_{\un d}\tilde G^{\ov c\un d\un a\un c}+8G^{\ov c\un c}{}_{\un d}G^{\ov b\un a\un b\un d}+8G_{\un d}{}^{\ov c\un b\ov b\un a}G^{\un c\un d}\big)+F_{\un c\un d\un e}\big(G_{\ov c}{}^{\un d\un a\un b}\{-24G^{\ov c\ov b\un c\ov a\un e}+16\tilde G^{\ov a\ov b\un c\ov c\un e}\}+\tilde G_{\ov c}{}^{\un a\un b\un c}\{-27G^{\ov c\ov a\un e\ov b\un d}+G^{\un d\ov c\un e\ov b\ov a}\}+G^{\un a\un c}\{\tfrac{3}{8}G^{\un d\ov b\ov a\un e\un b}-\tfrac{3}{8}G^{\un d\ov b\un e\ov a\un b}\}+G^{\un b\un c}\{-\tfrac{3}{16}F_{\un f}{}^{\ov a\ov b}D^{\un d}F^{\un a\un e\un f}+\tfrac{3}{8}G^{\un d\ov b\un e\ov a\un a}\}+G^{\un c\un b\un e}\{\tfrac{25}{8}G^{\ov a\un a\ov b\un d}-\tfrac{25}{8}G^{\ov a\un d\ov b\un a}\}-2F^{\un e\ov a\ov b}D^{\un b}F^{\un a\un c}{}_{\un f}G^{\un d\un f}-24G_{\ov c}{}^{\ov b\un d\ov a\un c}G^{\ov c\un a\un b\un e}+32G^{\ov a\un e}{}_{\ov c}{}^{\un d}G^{\un b\ov b\ov c\un c\un a}-16G^{\ov b\un d}{}_{\ov c}{}^{\un e}G^{\un b\ov a\ov c\un c\un a}-32G^{\ov b\un e}{}_{\ov c}{}^{\un d}G^{\un c\ov c\ov a\un a\un b}+G_{\ov c}{}^{\un c\un a\un b}G^{\un d\ov c\un e\ov a\ov b}+\tfrac{35}{8}G^{\un c\ov b\un b\ov a\un e}G^{\un a\un d}\big)+F^{\un a\ov a}{}_{\ov c}\big(G_{\ov d\un c}{}^{\un b}{}_{\un d}\{-12G^{\ov d\ov b\un c\ov c\un d}-8G^{\un d\ov b\ov c\ov d\un c}+12G^{\un c\ov d\un d\ov b\ov c}-8G^{\un d\ov d\un c\ov b\ov c}\}+G^{\ov b\ov c}{}_{\ov d\un c}\{16F_{\ov e}{}^{\un b}{}_{\un d}D^{\un d}F^{\un c\ov d\ov e}+\tfrac{23}{8}G^{\ov d\un b\un c}-\tfrac{29}{8}G^{\ov d\un c\un b}\}+G^{\ov b}{}_{\un c}{}^{\ov c}{}_{\un d}\{-4G^{\un c\un d\un b}-6G^{\un d\un b\un c}+2G^{\un d\un c\un b}\}+G^{\ov b}{}_{\ov d\ov e\un c}\{-12G^{\un b\ov d\ov c\ov e\un c}+12G^{\un c\ov e\un b\ov d\ov c}\}+G^{\ov b}{}_{\un c\ov d\un d}\{20G^{\un b\ov d\un d\ov c\un c}-4G^{\un c\ov d\un d\ov c\un b}\}-2G_{\ov d\ov e}{}^{\ov b}{}_{\un c}G^{\un b\ov c\un c\ov e\ov d}-6G_{\un c}{}^{\ov b\un b\ov c}{}_{\un d}G^{\un c\un d}\big)+G_{\un c\un d}\big(F^{\un b\un d}{}_{\un e}\{-\tfrac{23}{16}F_{\un f}{}^{\ov a\ov b}D^{\un e}F^{\un a\un c\un f}-4G^{\un a\ov b\ov a\un e\un c}+\tfrac{9}{8}G^{\un e\ov a\un c\ov b\un a}\}+F^{\un b\ov b}{}_{\ov c}\{-4G^{\un d\ov c\ov a\un a\un c}+6G^{\un a\ov a\un c\ov c\un d}\}+D_{\ov c}F^{\un d\ov a\ov b}\{4\tilde G^{\ov c\un b\un a\un c}+\tfrac{7}{16}\tilde G^{\ov c\un c\un a\un b}\}-4F^{\un a\ov b}{}_{\ov c}G^{\un d\ov a\ov c\un b\un c}-6F^{\un b\un c}{}_{\un e}G^{\un d\ov a\ov b\un a\un e}+F^{\un c\ov a\ov b}G^{\un b\un a\un d}+F^{\un d\ov a\ov b}G^{\un a\un c\un b}+6F_{\ov c}{}^{\un b\un d}G^{\un a\ov b\ov a\ov c\un c}+\tfrac{7}{16}D_{\ov c}F^{\un a\un b\un d}G^{\ov a\ov b\ov c\un c}+2D_{\ov c}F^{\un b\ov a\ov b}\tilde G^{\ov c\un c\un a\un d}-4D_{\ov c}F^{\un c\ov a\ov b}G^{\ov c\un b\un a\un d}\big)+G^{\ov a\ov b}{}_{\ov c\un c}\big(F^{\un a}{}_{\ov d\ov e}\{-\tfrac{11}{2}G^{\ov c\ov e\un c\ov d\un b}+2\tilde G^{\ov e\ov d\un b\ov c\un c}-2G^{\un b\ov c\un c\ov e\ov d}\}+F^{\un b}{}_{\ov d\ov e}\{4G^{\un a\ov e\ov d\ov c\un c}-4G^{\un c\ov c\un a\ov e\ov d}\}+D^{\un c}F_{\un d}{}^{\ov c}{}_{\ov d}\{-12G^{\ov d\un d\un a\un b}+16\tilde G^{\ov d\un a\un b\un d}\}+D_{\un d}F^{\un c\ov c}{}_{\ov d}\{-8\tilde G^{\ov d\un a\un b\un d}+2\tilde G^{\ov d\un d\un a\un b}\}+D_{\ov d}F^{\ov c\un b}{}_{\un d}\{-8G^{\ov d\un a\un c\un d}-3\tilde G^{\ov d\un d\un a\un c}\}-\tfrac{3}{2}D^{\ov c}F^{\un a\un c}{}_{\un d}G^{\un b\un d}+11D_{\ov d}F^{\ov c\un a}{}_{\un d}\tilde G^{\ov d\un c\un b\un d}\big)+\tilde G_{\ov c\un c}{}^{\un a}{}_{\un d}\big(F^{\un d\ov a\ov b}\{2F_{\ov d}{}^{\un b}{}_{\un e}D^{\un e}F^{\un c\ov c\ov d}+\tfrac{39}{16}G^{\ov c\un b\un c}-\tfrac{13}{16}G^{\ov c\un c\un b}\}+3F^{\un b\ov a}{}_{\ov d}G^{\ov c\ov b\un c\ov d\un d}-3F^{\un b\un d}{}_{\un e}G^{\ov c\ov a\un c\ov b\un e}-4F^{\un c\ov a\ov b}G^{\ov c\un b\un d}+3D^{\ov c}F^{\un b\un c}{}_{\un e}G^{\ov a\un d\ov b\un e}+\tfrac{3}{2}D^{\ov c}F^{\un c\ov a\ov b}G^{\un b\un d}+\tfrac{3}{2}D^{\ov c}F^{\un c\ov a}{}_{\ov d}G^{\ov b\un b\ov d\un d}+\tfrac{45}{8}D^{\ov c}F^{\un d\ov a\ov b}G^{\un b\un c}+16D_{\un e}F^{\un c\ov a\ov b}G^{\ov c\un e\un b\un d}\big)+G^{\ov b}{}_{\un c\ov c\un d}\big(D_{\ov d}F^{\un d\ov a\ov c}\{24G^{\ov d\un a\un b\un c}-20\tilde G^{\ov d\un a\un b\un c}\}-16F^{\un a\ov c}{}_{\ov d}G^{\un c\ov d\un d\ov a\un b}-16F^{\un b\ov a}{}_{\ov d}G^{\un c\ov c\ov d\un a\un d}+32F^{\un b\ov c}{}_{\ov d}G^{\un a\ov a\un c\ov d\un d}+48F^{\un b\un c}{}_{\un e}G^{\un d\ov a\ov c\un e\un a}-6D^{\un a}F^{\un d\ov a\ov c}G^{\un b\un c}+16D^{\un b}F^{\un a\un d}{}_{\un e}G^{\ov a\un e\ov c\un c}-24D_{\ov d}F^{\un b\ov a\ov c}G^{\ov d\un a\un c\un d}+13D_{\ov d}F^{\un c\ov a\ov c}\tilde G^{\ov d\un d\un a\un b}\big)+F_{\ov c}{}^{\un b}{}_{\un c}\big(G^{\ov c}{}_{\un d}{}^{\un c}{}_{\un e}\{2F_{\un f}{}^{\ov a\ov b}D^{\un d}F^{\un a\un e\un f}-24G^{\un a\ov a\un d\ov b\un e}+24G^{\un a\ov a\un e\ov b\un d}-12G^{\un d\ov b\un e\ov a\un a}\}+G^{\ov b\un a}{}_{\ov d\un d}\{-12G^{\un c\ov c\un d\ov d\ov a}+20G^{\un d\ov c\un c\ov d\ov a}\}-8F_{\un d}{}^{\ov a\ov b}D_{\ov d}F^{\ov c\un a}{}_{\un e}G^{\ov d\un e\un c\un d}-24G^{\ov b}{}_{\un d\ov d}{}^{\un a}G^{\un c\ov c\un d\ov d\ov a}+2G_{\un d}{}^{\ov c\un c\ov b\ov a}G^{\un a\un d}\big)+G^{\ov b}{}_{\ov c\ov d\un c}\big(F^{\un a\ov c}{}_{\ov e}\{-8G^{\un b\ov e\ov a\ov d\un c}-4G^{\un b\ov d\un c\ov e\ov a}\}+F^{\un b\ov c}{}_{\ov e}\{12\tilde G^{\ov e\ov a\un a\ov d\un c}-40G^{\un a\ov e\ov a\ov d\un c}\}+D^{\un c}F_{\un d}{}^{\ov a\ov c}\{-16\tilde G^{\ov d\un b\un a\un d}+16\tilde G^{\ov d\un d\un a\un b}\}+\tilde G^{\ov d\un c\un b}{}_{\un d}\{-4D^{\un a}F^{\un d\ov a\ov c}+2D^{\un d}F^{\un a\ov a\ov c}\}\big)+D^{\ov a}F_{\un c\ov c\ov d}\big(G^{\ov c}{}_{\un d}{}^{\ov d\un b}\{-16G^{\ov b\un a\un c\un d}-16\tilde G^{\ov b\un d\un a\un c}\}+2G^{\ov c\ov d\ov b\un a}G^{\un b\un c}-G^{\ov c\ov d\ov b\un c}G^{\un a\un b}-8G^{\ov c\ov d}{}_{\ov e}{}^{\un b}G^{\ov b\un a\ov e\un c}+20G^{\ov c}{}_{\ov e}{}^{\ov b\un a}G^{\ov d\un c\ov e\un b}\big)+G_{\ov c\un c}{}^{\un b}{}_{\un d}\big(F^{\un a\ov b}{}_{\ov d}\{-8G^{\un d\ov d\ov a\ov c\un c}+12G^{\un c\ov c\un d\ov d\ov a}-8G^{\un d\ov c\un c\ov d\ov a}\}+4D^{\ov c}F^{\un a\un c}{}_{\un e}G^{\ov a\un e\ov b\un d}\big)+G^{\un b}{}_{\un c}\big(F_{\un d}{}^{\ov a\ov b}G^{\un c\un a\un d}-D^{\ov b}F^{\un c}{}_{\ov c\ov d}G^{\ov c\ov d\ov a\un a}+4D^{\un c}F_{\un d}{}^{\ov a}{}_{\ov c}G^{\ov b\un a\ov c\un d}+4D_{\ov c}F_{\un d}{}^{\ov a\ov b}G^{\ov c\un a\un c\un d}\big)+F^{\ov b}{}_{\un c\un d}\big(-2G^{\ov a\un a\un d}{}_{\un e}G^{\un b\un e\un c}-8G^{\ov a\un b\un a}{}_{\un e}G^{\un d\un e\un c}+4G^{\ov a\un b\un d}{}_{\un e}G^{\un a\un e\un c}\big)+D_{\ov c}F_{\un c\ov d\ov e}\big(-4G^{\ov a\ov b\ov c\un b}G^{\ov d\un a\ov e\un c}-8G^{\ov d\ov e\ov b\un a}G^{\ov a\un c\ov c\un b}-4G^{\ov d\ov e\ov b\un c}G^{\ov a\un a\ov c\un b}\big)+\tilde G_{\ov c}{}^{\un a\un b}{}_{\un c}\big(-\tfrac{11}{2}F_{\un d}{}^{\ov a\ov b}G^{\ov c\un c\un d}+27D^{\ov c}F_{\un d}{}^{\ov b}{}_{\ov d}G^{\ov a\un c\ov d\un d}+D_{\un d}F_{\un e}{}^{\ov a\ov b}\tilde G^{\ov c\un e\un c\un d}\big)+D^{\ov b}F_{\un c\ov c\ov d}\big(-10G^{\ov c}{}_{\ov e}{}^{\ov a\un a}G^{\ov d\un c\ov e\un b}-20G^{\ov d}{}_{\ov e}{}^{\ov a\un a}G^{\ov c\un b\ov e\un c}\big)+G^{\ov a}{}_{\ov c\un c\ov d\un d}\big(16F^{\un a\ov c\ov d}G^{\ov b\un b\un c\un d}-24F^{\un b\un c\un d}G^{\ov c\ov d\ov b\un a}\big)+\tilde G^{\ov a}{}_{\un c}{}^{\un a}{}_{\un d}\big(16F^{\un b}{}_{\ov c\ov d}G^{\ov b\ov d\un d\ov c\un c}+\tfrac{1}{2}D^{\un d}F^{\un c}{}_{\ov c\ov d}G^{\ov c\ov d\ov b\un b}\big)+G_{\un c\un d\un e}\big(-F^{\ov a\un b\un e}\tilde G^{\ov b\un d\un a\un c}+4F^{\ov b\un b\un e}G^{\ov a\un c\un a\un d}\big)+8F^{\ov a}{}_{\un c\un d}G^{\ov b\un a}{}_{\ov c}{}^{\un d}G^{\ov c\un b\un c}+2D^{\ov a}F^{\un b}{}_{\ov c\ov d}G^{\ov c\ov d\ov b}{}_{\un c}G^{\un a\un c}+D_{\un c}F_{\un d}{}^{\ov a\ov b}G_{\ov c\un e}{}^{\un a\un b}\tilde G^{\ov c\un d\un c\un e}+8D_{\ov c}F_{\un c\un d\un e}G^{\ov a\un d\ov b\un e}G^{\ov c\un b\un a\un c}\big]$\allowbreak\ 
$+G_{\ov a\ov b\ov c\un a}\big[F_{\ov d}{}^{\un a}{}_{\un b}\big(F_{\un c}{}^{\ov a}{}_{\ov e}\{F^{\ov d\un b}{}_{\un d}\big[2F^{\ov c\un d}{}_{\un e}D^{\un e}F^{\un c\ov b\ov e}-12G^{\un c\ov b\ov e\ov c\un d}+2G^{\un d\ov c\un c\ov b\ov e}\big]+F^{\un c\ov b}{}_{\ov f}\big[-12G^{\ov c\ov f\ov e\ov d\un b}-10G^{\ov d\ov f\ov e\ov c\un b}\big]+7D^{\ov d}F^{\un b\ov c}{}_{\ov f}G^{\ov b\ov e\ov f\un c}+3D^{\ov d}F^{\un b\un c}{}_{\un d}G^{\ov b\ov e\ov c\un d}\}+F^{\ov d}{}_{\un c\un d}\{F_{\ov e}{}^{\un b\un d}\big[\tfrac{3}{2}F_{\un e}{}^{\ov a\ov b}D^{\ov e}F^{\ov c\un c\un e}-\tfrac{3}{2}G^{\ov e\ov b\ov a\ov c\un c}\big]+F^{\un b}\big[\tfrac{3}{2}G^{\un d\ov b\ov a\ov c\un c}+\tfrac{3}{2}G^{\un d\ov c\un c\ov b\ov a}\big]+F^{\un d}\big[\tfrac{1}{2}G^{\un b\ov b\ov a\ov c\un c}+\tfrac{1}{2}G^{\un b\ov c\un c\ov b\ov a}\big]\}+G^{\ov a\ov b}{}_{\ov e\un c}\{F^{\ov d\un b}{}_{\un d}D^{\un d}F^{\un c\ov c\ov e}-\tfrac{7}{2}G^{\ov d\ov c\un b\ov e\un c}+7G^{\ov d\ov e\un b\ov c\un c}+2\tilde G^{\ov c\ov e\un c\ov d\un b}-4G^{\un c\ov c\ov e\ov d\un b}-4G^{\un b\ov d\un c\ov e\ov c}\}+F_{\un c}{}^{\ov a\ov b}\{F^{\un c}{}_{\ov e\ov f}\big[G^{\ov c\ov f\ov e\ov d\un b}+\tfrac{3}{4}G^{\ov d\ov f\ov e\ov c\un b}\big]+D^{\ov d}F^{\ov c\un c}{}_{\un d}\big[-2F_{\ov e}{}^{\un b}{}_{\un e}F^{\ov e\un d\un e}-2F^{\un b}F^{\un d}\big]-\tfrac{3}{4}D^{\ov d}F^{\ov c\un b}{}_{\un d}G^{\un c\un d}\}+F_{\un c}{}^{\ov b}{}_{\ov e}\{F^{\ov d\un b}{}_{\un d}\big[10G^{\ov c\ov e\un c\ov a\un d}-8G^{\un c\ov c\un d\ov e\ov a}\big]+F^{\un c\ov e}{}_{\ov f}\big[-12G^{\ov c\ov f\ov a\ov d\un b}-10G^{\ov d\ov f\ov a\ov c\un b}\big]\}+G^{\ov a\ov b\ov c}{}_{\un c}\{\tfrac{3}{2}F_{\ov e}{}^{\un b}{}_{\un d}D^{\ov e}F^{\ov d\un c\un d}+2F_{\ov e}{}^{\un c}{}_{\un d}D^{\un d}F^{\un b\ov d\ov e}-\tfrac{3}{2}D_{\un d}F^{\ov d\un c\un d}F^{\un b}-\tfrac{13}{16}G^{\ov d\un b\un c}\}+F_{\ov e}{}^{\un b}{}_{\un c}F^{\ov e\un c}{}_{\un d}\big[2G^{\ov c\ov b\ov a\ov d\un d}+2G^{\ov d\ov b\ov a\ov c\un d}\big]+F^{\un b}F_{\un c}\big[-2G^{\ov c\ov b\ov a\ov d\un c}-2G^{\ov d\ov b\ov a\ov c\un c}\big]+G^{\ov b}{}_{\ov e}{}^{\ov c}{}_{\un c}\{-8G^{\un c\ov e\ov a\ov d\un b}-4G^{\un c\ov d\un b\ov e\ov a}\}+G^{\ov d}{}_{\un c}{}^{\un b}{}_{\un d}\{-2G^{\un c\ov b\ov a\ov c\un d}-2G^{\un c\ov c\un d\ov b\ov a}\}+8G^{\ov c\ov a}{}_{\un c}{}^{\ov b}{}_{\un d}\tilde G^{\ov d\un b\un c\un d}-8G^{\ov c\ov b}{}_{\un c}{}^{\ov a}{}_{\un d}G^{\ov d\un b\un c\un d}+3G^{\ov d\ov a}{}_{\un c}{}^{\ov b}{}_{\un d}\tilde G^{\ov c\un b\un c\un d}\big)+F^{\un a}\big(F_{\un b}\{F_{\un c}{}^{\ov a}{}_{\ov d}\big[-2F^{\ov c\un b}{}_{\un d}D^{\un d}F^{\un c\ov b\ov d}-8G^{\ov c\ov d\un b\ov b\un c}+8G^{\un c\ov b\ov d\ov c\un b}-2G^{\un b\ov c\un c\ov b\ov d}\big]+F_{\un c}{}^{\ov b}{}_{\ov d}\big[-8G^{\ov c\ov a\un b\ov d\un c}-6G^{\ov c\ov d\un c\ov a\un b}+4G^{\un c\ov c\un b\ov d\ov a}\big]+G^{\ov a\ov b}{}_{\ov d\un c}\big[-D^{\un b}F^{\un c\ov c\ov d}+2D^{\un c}F^{\un b\ov c\ov d}\big]-8F^{\un b}{}_{\un c\un d}G^{\ov c\ov a\un c\ov b\un d}+F_{\un c}{}^{\ov a\ov b}G^{\ov c\un b\un c}+D^{\ov c}F_{\un c}{}^{\ov a\ov b}G^{\un b\un c}-4D_{\un c}F^{\un b\ov a}{}_{\ov d}G^{\ov b\ov d\ov c\un c}\}+F_{\un b}{}^{\ov a\ov b}\{D_{\un c}F_{\un d}{}^{\ov c}{}_{\ov d}\big[-2G^{\ov d\un c\un b\un d}+G^{\ov d\un d\un b\un c}-\tfrac{3}{2}\tilde G^{\ov d\un b\un c\un d}\big]-\tfrac{3}{4}F^{\ov c}{}_{\un c\un d}G^{\un d\un c\un b}-\tfrac{3}{4}D_{\un c}F^{\ov c}{}_{\un d}{}^{\un c}G^{\un b\un d}+\tfrac{1}{2}D_{\un c}F^{\un b}{}_{\ov d\ov e}G^{\ov d\ov e\ov c\un c}\}+F_{\un b}{}^{\ov a}{}_{\ov d}\{6F^{\ov c}{}_{\un c\un d}G^{\un d\ov d\un c\ov b\un b}+3F^{\un b}{}_{\un c\un d}G^{\un c\ov c\un d\ov b\ov d}+4D_{\un c}F^{\un b\ov c}{}_{\ov e}G^{\ov b\ov d\ov e\un c}+3D_{\un c}F^{\un b\un c}{}_{\un d}G^{\ov b\ov d\ov c\un d}-3D_{\un c}F^{\un c\ov c}{}_{\ov e}G^{\ov b\ov d\ov e\un b}\}+F_{\un b\ov d\ov e}\{\tfrac{9}{16}D^{\un b}F_{\un c}{}^{\ov d\ov e}G^{\ov a\ov b\ov c\un c}+\tfrac{1}{2}D_{\un c}F^{\un b\ov a\ov b}G^{\ov d\ov e\ov c\un c}+\tfrac{13}{16}D_{\un c}F^{\un c\ov d\ov e}G^{\ov a\ov b\ov c\un b}\}+\tilde G^{\ov c}{}_{\un b\un c\un d}\{-3G^{\un b\ov a\un c\ov b\un d}+3G^{\un c\ov b\un b\ov a\un d}-3G^{\un c\ov b\un d\ov a\un b}\}+F^{\ov c}{}_{\un b\un c}F_{\un d}{}^{\ov b}{}_{\ov d}\big[6G^{\un c\ov a\un b\ov d\un d}+4G^{\un c\ov d\un d\ov a\un b}\big]+G^{\ov a\ov b}{}_{\ov d\un b}\{\tfrac{3}{2}G^{\ov c\ov d\un b}-3G^{\ov d\ov c\un b}\}+G_{\un b\un c}\{-\tfrac{7}{16}G^{\un b\ov b\ov a\ov c\un c}-\tfrac{7}{16}G^{\un b\ov c\un c\ov b\ov a}\}\big)+F_{\un b}{}^{\ov b}{}_{\ov d}\big(G^{\un a}{}_{\un c}\{4F^{\ov a\un c}{}_{\un d}D^{\un d}F^{\un b\ov c\ov d}+\tfrac{23}{8}G^{\ov c\ov a\un c\ov d\un b}+8G^{\un b\ov d\ov c\ov a\un c}+4G^{\un c\ov d\ov a\ov c\un b}+8G^{\un b\ov d\un c\ov c\ov a}+2G^{\un c\ov c\un b\ov d\ov a}\}+F_{\un c}{}^{\ov a}{}_{\ov e}\{F^{\un c\ov e}{}_{\ov f}\big[-11G^{\ov c\ov f\un a\ov d\un b}-6\tilde G^{\ov d\ov f\un b\ov c\un a}+24G^{\un b\ov d\ov f\ov c\un a}\big]-5F^{\ov c\un a}{}_{\un d}G^{\un d\ov d\un b\ov e\un c}\}+G^{\ov c\ov d\ov a}{}_{\ov e\un c}\{8G^{\ov e\un b\un a\un c}-8G^{\ov e\un c\un a\un b}+8\tilde G^{\ov e\un a\un b\un c}-4\tilde G^{\ov e\un c\un a\un b}\}+G_{\ov e}{}^{\ov d\ov a\ov c}{}_{\un c}\{8G^{\ov e\un b\un a\un c}-8G^{\ov e\un c\un a\un b}-3\tilde G^{\ov e\un c\un a\un b}\}+G_{\ov e\ov f}{}^{\ov d\un b}\{-\tfrac{7}{2}F_{\un c}{}^{\ov e\ov f}D^{\ov c}F^{\ov a\un a\un c}+4G^{\ov a\ov f\ov e\ov c\un a}+\tfrac{7}{2}G^{\ov c\ov f\ov e\ov a\un a}\}+F^{\ov a}{}_{\un c\un d}\{4F^{\ov c\un a\un d}G^{\ov d\un b\un c}-4F^{\un b\ov c\ov d}G^{\un d\un a\un c}\}+\tilde G^{\ov c\un a}{}_{\un c\un d}\{12G^{\un b\ov d\un c\ov a\un d}-2G^{\un c\ov d\un b\ov a\un d}\}+24G^{\ov c\un a}{}_{\un c\un d}G^{\un b\ov d\un c\ov a\un d}+12G^{\ov c}{}_{\un c}{}^{\un a}{}_{\un d}G^{\un c\ov d\un d\ov a\un b}+16G^{\ov c}{}_{\un c}{}^{\un b}{}_{\un d}G^{\un d\ov d\un c\ov a\un a}\big)+F_{\un b}{}^{\ov a\ov b}\big(F_{\un c\ov d\ov e}\{F^{\un b\un c}{}_{\un d}\big[-\tilde G^{\ov e\ov d\un d\ov c\un a}+G^{\un d\ov e\ov d\ov c\un a}+G^{\un d\ov c\un a\ov e\ov d}\big]+F^{\un c\ov e}{}_{\ov f}\big[\tfrac{29}{8}G^{\ov c\ov f\un a\ov d\un b}-4G^{\un a\ov f\ov c\ov d\un b}\big]-2D^{\ov d}F^{\ov c\un b}{}_{\un d}G^{\ov e\un c\un a\un d}+2D_{\un d}F^{\un c\ov c\ov e}G^{\ov d\un d\un a\un b}+\tfrac{7}{16}D_{\ov f}F^{\ov c\un b\un c}G^{\ov d\ov e\ov f\un a}\}+G_{\ov d\un c}{}^{\un b}{}_{\un d}\{4F^{\un c\un d}{}_{\un e}D^{\un e}F^{\un a\ov c\ov d}+D^{\un d}F^{\un a\ov c\ov d}F^{\un c}+8G^{\un a\ov d\ov c\un c\un d}+4G^{\un a\ov d\un c\ov c\un d}-8G^{\un c\ov d\un a\ov c\un d}-2G^{\un d\ov d\un c\ov c\un a}\}+F_{\un c}\{F^{\un b}{}_{\ov d\ov e}\big[-\tfrac{1}{4}G^{\un a\ov e\ov d\ov c\un c}-\tfrac{1}{4}G^{\un a\ov c\un c\ov e\ov d}\big]-\tfrac{13}{16}D_{\un d}F^{\ov c\un b\un d}G^{\un a\un c}-\tfrac{1}{2}D_{\un d}F^{\un c\ov c}{}_{\ov d}G^{\ov d\un d\un a\un b}\}+G_{\ov d\ov e\ov f\un c}\{F^{\ov c\un a\un c}D^{\ov f}F^{\un b\ov d\ov e}-F^{\un b\ov d\ov e}D^{\un c}F^{\un a\ov c\ov f}\}+G^{\ov c\un a}{}_{\un c\un d}\{G^{\un b\un d\un c}-G^{\un d\un b\un c}\}+4F_{\un c\un d\un e}D_{\ov d}F^{\ov c\un b\un c}G^{\ov d\un d\un a\un e}-\tfrac{27}{64}G^{\ov c\un a}{}_{\un c}G^{\un b\un c}-\tfrac{9}{32}G^{\ov c}{}_{\un c}{}^{\un b}G^{\un a\un c}+G^{\ov c}{}_{\un c}{}^{\un a}{}_{\un d}G^{\un c\un d\un b}\big)+F_{\un b}{}^{\ov a}{}_{\ov d}\big(G^{\ov b\ov d}{}_{\ov e\un c}\{-4F^{\un a\ov c}{}_{\ov f}D^{\ov f}F^{\ov e\un b\un c}+8G^{\un a\ov c\un b\ov e\un c}-8G^{\un a\ov e\un c\ov c\un b}+4G^{\un b\ov e\un c\ov c\un a}+16G^{\un c\ov e\un a\ov c\un b}\}+F_{\un c\ov e\ov f}\{G^{\ov e\ov f\ov c\un a}\big[-4D^{\un b}F^{\un c\ov b\ov d}+3D^{\un c}F^{\un b\ov b\ov d}\big]+28D^{\un c}F^{\un b\ov d\ov f}G^{\ov b\ov e\ov c\un a}\}+G^{\un b}{}_{\un c}\{\tfrac{7}{2}G^{\ov c\ov d\un a\ov b\un c}+2\tilde G^{\ov b\ov d\un c\ov c\un a}-4G^{\un c\ov b\ov d\ov c\un a}\}+F_{\un c}\{-\tfrac{1}{2}D^{\un b}F^{\un a\un c}{}_{\un d}G^{\ov b\ov d\ov c\un d}+D^{\un b}F^{\un c\ov c}{}_{\ov e}G^{\ov b\ov d\ov e\un a}\}-4F_{\ov e\un c\un d}D^{\un b}F^{\ov e\un a\un d}G^{\ov b\ov d\ov c\un c}+11G_{\ov e}{}^{\ov b\ov d\ov c}{}_{\un c}\tilde G^{\ov e\un a\un b\un c}+\tfrac{23}{8}G^{\ov c\ov d}{}_{\un c}{}^{\ov b\un b}G^{\un a\un c}-18G^{\ov c\un a}{}_{\un c\un d}G^{\un d\ov d\un b\ov b\un c}\big)+F_{\un b}\big(G^{\ov a\ov b}{}_{\ov d\un c}\{\tfrac{1}{2}G^{\un a\ov d\ov c\un b\un c}-G^{\un a\ov d\un b\ov c\un c}+\tfrac{1}{2}G^{\un c\ov d\un b\ov c\un a}\}+G^{\ov a\ov b\ov c}{}_{\un c}\{-\tfrac{1}{2}F_{\ov d}{}^{\un c}{}_{\un d}D^{\un d}F^{\ov d\un a\un b}+\tfrac{3}{16}G^{\un c\un b\un a}\}+\tilde G^{\ov c}{}_{\un c}{}^{\un b}{}_{\un d}\{G^{\un a\ov b\un c\ov a\un d}-G^{\un a\ov b\un d\ov a\un c}\}+G^{\un a\un b}\{-\tfrac{13}{16}F^{\ov c}{}_{\un c\un d}D^{\un d}F^{\un c\ov a\ov b}+D^{\ov c}F_{\un c}{}^{\ov a\ov b}F^{\un c}\}+G^{\un a}{}_{\un c}\{-\tfrac{3}{16}G^{\un c\ov b\ov a\ov c\un b}-\tfrac{3}{16}G^{\un c\ov c\un b\ov b\ov a}\}-F^{\un a\ov a}{}_{\ov d}D_{\un c}F^{\un b\ov c}{}_{\ov e}G^{\ov b\ov d\ov e\un c}-G^{\ov c\un a}{}_{\un c\un d}G^{\un d\ov b\un b\ov a\un c}-G^{\ov c}{}_{\un c}{}^{\un b}{}_{\un d}G^{\un c\ov b\un d\ov a\un a}-\tfrac{9}{16}G^{\un a\ov b\ov a\ov c}{}_{\un c}G^{\un b\un c}\big)+F^{\ov c\un a}{}_{\un b}\big(G^{\ov b}{}_{\ov d\ov e\un c}\{-2G^{\un b\ov d\ov a\ov e\un c}+8G^{\un c\ov d\ov a\ov e\un b}-2G^{\un b\ov e\un c\ov d\ov a}+8G^{\un c\ov e\un b\ov d\ov a}\}+G_{\ov d\ov e}{}^{\ov a}{}_{\un c}\{G^{\un b\ov e\ov d\ov b\un c}-4G^{\un c\ov e\ov d\ov b\un b}+G^{\un b\ov b\un c\ov e\ov d}-4G^{\un c\ov b\un b\ov e\ov d}\}+8F^{\ov a\un b}{}_{\un c}F_{\un d\ov d\ov e}G^{\ov b\ov e\un d\ov d\un c}-15G^{\ov a}{}_{\ov d\ov e\un c}G^{\ov e\ov b\un c\ov d\un b}-16G_{\ov d\ov e}{}^{\ov b}{}_{\un c}G^{\ov a\ov e\un c\ov d\un b}+8G^{\ov a}{}_{\un c\un d}G^{\ov b\un c\un b\un d}-\tfrac{5}{4}G^{\un b\ov a}{}_{\un c}{}^{\ov b}{}_{\un d}G^{\un c\un d}\big)+F_{\ov d\un b\un c}\big(G^{\ov c\ov b}{}_{\un d}{}^{\ov a\un b}\{-15G^{\ov d\un c\un a\un d}+8G^{\ov d\un d\un a\un c}-8\tilde G^{\ov d\un a\un c\un d}\}+G^{\ov d\ov b}{}_{\un d}{}^{\ov a\un b}\{-8G^{\ov c\un c\un a\un d}+4\tilde G^{\ov c\un a\un c\un d}\}+G^{\ov d\un c\un a}{}_{\un d}\{2G^{\un d\ov b\ov a\ov c\un b}+2G^{\un d\ov c\un b\ov b\ov a}\}+\tilde G^{\ov d\un a\un c}{}_{\un d}\{\tfrac{1}{2}G^{\un d\ov b\ov a\ov c\un b}+\tfrac{1}{2}G^{\un d\ov c\un b\ov b\ov a}\}-2G^{\ov a\ov b}{}_{\ov e}{}^{\un b}G^{\un a\ov d\un c\ov e\ov c}-8G^{\ov a}{}_{\ov e}{}^{\ov c\un b}G^{\un c\ov d\un a\ov b\ov e}+15G^{\ov b}{}_{\ov e}{}^{\ov c\un a}G^{\ov d\ov e\un c\ov a\un b}\big)+G_{\ov d\ov e}{}^{\ov b}{}_{\un b}\big(G^{\ov d\ov e\ov a}{}_{\un c}\{\tfrac{3}{4}D^{\ov c}F^{\un a\un b\un c}+2D^{\un a}F^{\ov c\un b\un c}+2D^{\un c}F^{\ov c\un a\un b}\}+F^{\un b\ov d}{}_{\ov f}\{8G^{\ov a\ov e\ov f\ov c\un a}+7G^{\ov c\ov e\ov f\ov a\un a}\}+D^{\ov a}F_{\un c}{}^{\ov d\ov e}\{4G^{\ov c\un a\un b\un c}+2\tilde G^{\ov c\un a\un b\un c}\}+\tfrac{7}{2}D^{\ov c}F^{\un a\ov a}{}_{\ov f}G^{\ov d\ov e\ov f\un b}-7D^{\ov c}F^{\un a\ov d}{}_{\ov f}G^{\ov e\ov f\ov a\un b}+4D_{\ov f}F^{\un b\ov d\ov e}G^{\ov a\ov f\ov c\un a}\big)+G^{\ov a\ov b}{}_{\ov d\un b}\big(D_{\ov e}F_{\un c}{}^{\ov c\ov d}\{4G^{\ov e\un b\un a\un c}-2G^{\ov e\un c\un a\un b}+\tfrac{11}{2}\tilde G^{\ov e\un a\un b\un c}-\tfrac{3}{4}\tilde G^{\ov e\un c\un a\un b}\}+F^{\un b}{}_{\ov e\ov f}\{\tfrac{13}{16}G^{\ov c\ov f\ov e\ov d\un a}+G^{\ov d\ov f\ov e\ov c\un a}\}+G^{\un b}{}_{\un c}\{-\tfrac{13}{16}D^{\ov c}F^{\ov d\un a\un c}-D^{\un c}F^{\un a\ov c\ov d}\}-D^{\un b}F_{\un c}{}^{\ov c\ov d}G^{\un a\un c}\big)+G_{\ov d\un b}{}^{\un a}{}_{\un c}\big(F^{\ov c\un c}{}_{\un d}\{-4G^{\ov d\ov b\un b\ov a\un d}+2\tilde G^{\ov b\ov a\un d\ov d\un b}\}+D^{\ov c}F_{\un d}{}^{\ov a\ov b}\{-2G^{\ov d\un b\un c\un d}+4\tilde G^{\ov d\un d\un b\un c}\}-8D^{\ov d}F^{\un c\ov a}{}_{\ov e}G^{\ov b\ov e\ov c\un b}+4D^{\ov d}F_{\un d}{}^{\ov a\ov b}\tilde G^{\ov c\un d\un b\un c}\big)+G_{\un b\un c}\big(F^{\un a\ov a}{}_{\ov d}\{-\tfrac{3}{8}G^{\ov c\ov d\un b\ov b\un c}-2G^{\un b\ov b\ov d\ov c\un c}\}-2F^{\ov a\un c}{}_{\un d}F^{\un a\ov c}{}_{\ov d}D^{\ov d}F^{\ov b\un b\un d}-\tfrac{11}{64}D^{\ov c}F^{\un c\ov a\ov b}G^{\un a\un b}-7D^{\ov c}F_{\ov d}{}^{\un a\un b}G^{\ov b\ov d\ov a\un c}-D^{\un b}F_{\un d}{}^{\ov a\ov b}G^{\ov c\un a\un c\un d}\big)+D_{\un b}F_{\ov d}{}^{\un a}{}_{\un c}\big(G^{\ov a\ov b\ov c}{}_{\un d}\{-2G^{\ov d\un b\un c\un d}+2G^{\ov d\un c\un b\un d}\}+4G^{\ov a}{}_{\ov e}{}^{\ov c\un b}G^{\ov b\ov e\ov d\un c}+4G^{\ov a}{}_{\ov e}{}^{\ov d\un b}G^{\ov b\ov e\ov c\un c}\big)+F_{\un b\ov d\ov e}\big(-12G^{\ov d}{}_{\ov f}{}^{\ov a\ov c\un a}G^{\ov b\ov f\ov e\un b}-\tfrac{25}{16}G_{\ov f}{}^{\ov b\ov a\ov c\un b}G^{\ov d\ov e\ov f\un a}+8G_{\ov f}{}^{\ov e\ov d\ov c\un a}G^{\ov b\ov f\ov a\un b}\big)+G^{\un a}{}_{\un b}\big(F^{\un b}{}_{\un c\un d}\{\tfrac{7}{8}G^{\ov c\ov a\un c\ov b\un d}+\tfrac{3}{16}G^{\un c\ov c\un d\ov b\ov a}\}+\tfrac{3}{16}D_{\un c}F_{\un d}{}^{\ov a\ov b}\tilde G^{\ov c\un d\un b\un c}\big)+G^{\ov a\ov b\ov c}{}_{\un b}\big(\tfrac{1}{2}D_{\un c}F_{\ov d}{}^{\un b}{}_{\un d}\tilde G^{\ov d\un a\un c\un d}+\tfrac{23}{16}D_{\ov d}F^{\un b}{}_{\ov e\ov f}G^{\ov e\ov f\ov d\un a}\big)+G^{\ov a}{}_{\ov d\ov e\un b}\big(-7D^{\ov c}F^{\un a\ov e}{}_{\ov f}G^{\ov b\ov d\ov f\un b}-\tfrac{3}{2}D^{\ov c}F^{\un a\un b}{}_{\un c}G^{\ov b\ov d\ov e\un c}\big)+G_{\ov d\ov e\ov f\un b}\big(D^{\ov c}F^{\un b\ov d\ov e}G^{\ov a\ov b\ov f\un a}+D^{\ov f}F^{\un b\ov a\ov b}G^{\ov d\ov e\ov c\un a}\big)-7F^{\ov a}{}_{\un b\un c}G^{\ov c}{}_{\un d}{}^{\un b}G^{\ov b\un c\un a\un d}-2F^{\ov b}{}_{\un b\un c}G_{\ov d\ov e}{}^{\ov a\un c}\tilde G^{\ov e\ov d\un b\ov c\un a}-11F^{\ov c}{}_{\un b\un c}G_{\ov d}{}^{\ov b}{}_{\un d}{}^{\ov a\un b}\tilde G^{\ov d\un a\un c\un d}-8F_{\un b}{}^{\ov c}{}_{\ov d}G^{\ov b\ov d\ov a}{}_{\un c}G^{\un b\un a\un c}+\tfrac{3}{2}D_{\ov d}F_{\un b}{}^{\ov a}{}_{\ov e}G^{\ov b\ov e\ov c}{}_{\un c}\tilde G^{\ov d\un b\un a\un c}\big]$\allowbreak\ 
$+G_{\ov a\un a\un b\un c}\big[G^{\un b}{}_{\un d}\big(F^{\ov a\un d}{}_{\un e}\{F_{\un f}\big[\tfrac{1}{4}D^{\un a}F^{\un c\un e\un f}-\tfrac{1}{2}D^{\un c}F^{\un a\un e\un f}\big]-\tfrac{1}{4}F^{\un a}{}_{\un f\un g}D^{\un f}F^{\un c\un e\un g}+\tfrac{3}{2}F_{\ov b}{}^{\un c}{}_{\un f}D^{\ov b}F^{\un a\un e\un f}-2F_{\ov b}{}^{\un e}{}_{\un f}D^{\un a}F^{\ov b\un c\un f}-\tfrac{3}{2}D_{\un f}F^{\un a\un e\un f}F^{\un c}+\tfrac{3}{4}D_{\un f}F^{\un c\un e\un f}F^{\un a}-G^{\un e\un a\un c}+G^{\un e\un c\un a}\}+F_{\ov b}{}^{\un d}{}_{\un e}\{F^{\un c}\big[D^{\un a}F^{\un e\ov a\ov b}+D^{\un e}F^{\un a\ov a\ov b}\big]-2D^{\un e}F^{\un c\ov a\ov b}F^{\un a}+4G^{\un a\ov b\un e\ov a\un c}-2G^{\un c\ov b\un e\ov a\un a}-8G^{\un e\ov b\un a\ov a\un c}\}+F^{\un d}{}_{\ov b\ov c}\{-\tilde G^{\ov c\ov b\un c\ov a\un a}+G^{\un c\ov c\ov b\ov a\un a}-G^{\un a\ov a\un c\ov c\ov b}+G^{\un c\ov a\un a\ov c\ov b}\}+D_{\ov b}F^{\ov a\un d}{}_{\un e}\{-\tfrac{11}{2}\tilde G^{\ov b\un a\un c\un e}+\tfrac{11}{2}\tilde G^{\ov b\un c\un a\un e}+\tfrac{3}{2}\tilde G^{\ov b\un e\un a\un c}\}+F^{\ov a\un c}{}_{\un e}\{-G^{\un a\un d\un e}+2G^{\un d\un a\un e}\}+F^{\un a\ov a}{}_{\ov b}\{-\tfrac{7}{2}F_{\ov c}{}^{\un c}{}_{\un e}D^{\ov c}F^{\ov b\un d\un e}+\tfrac{3}{2}D_{\un e}F^{\ov b\un d\un e}F^{\un c}\}+F^{\un a\un c}{}_{\un e}\{\tfrac{3}{2}D_{\un f}F^{\ov a\un d\un f}F^{\un e}+2G^{\ov a\un e\un d}\}+F_{\ov b}{}^{\un c\un d}\{\tfrac{1}{2}F^{\un a}{}_{\un e\un f}D^{\un e}F^{\un f\ov a\ov b}-\tfrac{3}{2}D_{\un e}F^{\un e\ov a\ov b}F^{\un a}\}+D^{\un a}F_{\un e}{}^{\ov a}{}_{\ov b}\{-6G^{\ov b\un e\un c\un d}-8\tilde G^{\ov b\un d\un c\un e}\}-2F^{\un a\un d}{}_{\un e}G^{\ov a\un c\un e}+8F^{\un a}{}_{\ov b\ov c}G^{\un c\ov b\un d\ov c\ov a}+F^{\un c\un d}{}_{\un e}G^{\ov a\un a\un e}+F^{\un c}{}_{\ov b\ov c}\tilde G^{\ov c\ov b\un d\ov a\un a}+2F_{\un e\ov b\ov c}F^{\ov c\un c\un e}D^{\ov b}F^{\ov a\un a\un d}+4D_{\un e}F^{\un a\ov a}{}_{\ov b}\tilde G^{\ov b\un d\un c\un e}-\tfrac{1}{2}D_{\un e}F^{\un a\un c}{}_{\un f}\tilde G^{\ov a\un d\un e\un f}\big)+F^{\un b}{}_{\ov b\ov c}\big(F_{\un d}\{F^{\un c}\big[2\tilde G^{\ov c\ov b\un d\ov a\un a}+2G^{\un a\ov c\ov b\ov a\un d}-G^{\un d\ov c\ov b\ov a\un a}+2G^{\un a\ov a\un d\ov c\ov b}-G^{\un d\ov a\un a\ov c\ov b}\big]+F^{\un a}\big[2\tilde G^{\ov c\ov b\un c\ov a\un d}-2G^{\un c\ov a\un d\ov c\ov b}+G^{\un d\ov a\un c\ov c\ov b}\big]-F^{\ov a\un c}{}_{\un e}G^{\un a\ov c\un d\ov b\un e}+\tfrac{1}{2}F^{\un a\ov a}{}_{\ov d}G^{\un c\ov d\un d\ov c\ov b}+\tfrac{1}{2}F^{\un a\un d}{}_{\un e}G^{\un c\ov a\un e\ov c\ov b}-F^{\un c\ov a}{}_{\ov d}G^{\un a\ov d\un d\ov c\ov b}-\tfrac{1}{2}F^{\un c\un d}{}_{\un e}G^{\un a\ov a\un e\ov c\ov b}\}+F_{\ov d}{}^{\un c}{}_{\un d}\{F^{\ov d\un d}{}_{\un e}\big[-4G^{\un a\ov c\ov b\ov a\un e}+G^{\un e\ov c\ov b\ov a\un a}-4G^{\un a\ov a\un e\ov c\ov b}+G^{\un e\ov a\un a\ov c\ov b}\big]+2F^{\ov a\un a}{}_{\un e}\tilde G^{\ov c\ov b\un e\ov d\un d}-4F^{\un a\ov a}{}_{\ov e}G^{\ov e\ov c\ov b\ov d\un d}\}+G_{\un d}{}^{\ov a}{}_{\un e}{}^{\ov c\ov b}\{-\tfrac{1}{2}F^{\un a\un c}{}_{\un f}F^{\un d\un e\un f}+\tfrac{3}{2}F^{\un a\un d\un e}F^{\un c}-\tfrac{1}{2}F^{\un a\un d}{}_{\un f}F^{\un c\un e\un f}-\tfrac{3}{2}F^{\un c\un d\un e}F^{\un a}\}+F_{\un d}{}^{\ov a}{}_{\ov d}\{-8F^{\ov d\un d}{}_{\un e}G^{\un c\ov c\un a\ov b\un e}+F^{\un a}G^{\un d\ov d\un c\ov c\ov b}-2F^{\un c}G^{\un d\ov d\un a\ov c\ov b}\}+G^{\ov a\ov c\ov b}{}_{\ov d\un d}\{-4\tilde G^{\ov d\un a\un c\un d}+4\tilde G^{\ov d\un c\un a\un d}+2\tilde G^{\ov d\un d\un a\un c}\}+G^{\un c}{}_{\un d}\{G^{\un d\ov c\ov b\ov a\un a}-G^{\un a\ov a\un d\ov c\ov b}+G^{\un d\ov a\un a\ov c\ov b}\}+G_{\ov d}{}^{\ov c\ov b\ov a}{}_{\un d}\{-\tfrac{11}{2}\tilde G^{\ov d\un a\un c\un d}+\tfrac{11}{2}\tilde G^{\ov d\un c\un a\un d}\}+G^{\un a}{}_{\un d}\{G^{\un c\ov a\un d\ov c\ov b}-G^{\un d\ov a\un c\ov c\ov b}\}-8F^{\un a}{}_{\un d\un e}F^{\un c\un d}{}_{\un f}\tilde G^{\ov c\ov b\un f\ov a\un e}+16G^{\ov a\un c}{}_{\un d\un e}G^{\un e\ov c\un a\ov b\un d}\big)+F_{\un d\ov b\ov c}\big(F^{\un c}\{F^{\ov a\un a}{}_{\un e}G^{\un d\ov b\un b\ov c\un e}+4F^{\un a}G^{\ov a\ov c\un d\ov b\un b}\}+G_{\ov d}{}^{\ov c\ov b\ov a\un c}\{-4G^{\ov d\un a\un b\un d}+4G^{\ov d\un b\un a\un d}\}+\tilde G^{\ov a\un c\un d}{}_{\un e}\{2G^{\un a\ov c\un b\ov b\un e}+4G^{\un a\ov c\un e\ov b\un b}\}-4G^{\ov a\ov c\ov b}{}_{\ov d}{}^{\un c}G^{\ov d\un a\un b\un d}+4G_{\ov d}{}^{\ov c\ov b\ov a\un a}G^{\ov d\un c\un b\un d}-4G^{\ov a\ov c\un a\ov b\un b}G^{\un c\un d}-12G^{\ov a\un a\un c}{}_{\un e}G^{\un d\ov c\un e\ov b\un b}-8G^{\ov a\un a\un d}{}_{\un e}G^{\un e\ov c\un b\ov b\un c}-24G^{\ov a\un c\un a}{}_{\un e}G^{\un d\ov b\un b\ov c\un e}+8G^{\ov a\un c\un d}{}_{\un e}G^{\un a\ov c\un b\ov b\un e}-4\tilde G^{\ov a\un a\un d}{}_{\un e}G^{\un c\ov c\un e\ov b\un b}\big)+G_{\un d}{}^{\un b}{}_{\un e}\big(F^{\un a}\{F^{\ov a\un c\un e}F^{\un d}-2F^{\ov a\un d\un e}F^{\un c}-G^{\ov a\un d\un c\un e}\}+F^{\un a\un c}{}_{\un f}\{-8G^{\ov a\un f\un d\un e}-\tfrac{1}{2}\tilde G^{\ov a\un e\un d\un f}\}+F^{\un c}\{-\tfrac{1}{2}G^{\ov a\un a\un d\un e}+\tfrac{1}{2}\tilde G^{\ov a\un e\un a\un d}\}-F^{\ov a\un c\un e}G^{\un a\un d}+F^{\ov a\un d\un e}G^{\un a\un c}+\tfrac{1}{2}F^{\un a\ov a}{}_{\ov b}\tilde G^{\ov b\un e\un c\un d}+4F^{\un a\un d}{}_{\un f}G^{\ov a\un f\un c\un e}+\tfrac{1}{2}F^{\un c\un d}{}_{\un f}\tilde G^{\ov a\un e\un a\un f}\big)+G^{\ov a}{}_{\un d}{}^{\un b}\big(F^{\un a\un d}{}_{\un e}\{2F^{\un c}F^{\un e}-2G^{\un c\un e}\}+F^{\un c\un d}{}_{\un e}\{-2F^{\un a}F^{\un e}+2G^{\un a\un e}\}+F_{\ov b}{}^{\un c}{}_{\un e}\{4\tilde G^{\ov b\un a\un d\un e}-2\tilde G^{\ov b\un e\un a\un d}\}+2F^{\un a\un c}{}_{\un e}G^{\un d\un e}\big)+G_{\un d\un e}{}^{\un b}\big(F^{\un c}\{-\tfrac{3}{2}G^{\ov a\un a\un d\un e}+2G^{\ov a\un d\un a\un e}+\tfrac{3}{2}\tilde G^{\ov a\un e\un a\un d}\}+F^{\un a}\{-G^{\ov a\un d\un c\un e}-\tfrac{3}{2}\tilde G^{\ov a\un e\un c\un d}\}+\tfrac{1}{2}F^{\un a\un d}{}_{\un f}\tilde G^{\ov a\un e\un c\un f}\big)+F_{\un d}\big(\tilde G^{\ov a}{}_{\un e}{}^{\un a\un d}\{\tfrac{3}{2}G^{\un c\un b\un e}+\tfrac{1}{2}G^{\un c\un e\un b}\}+G^{\un a}{}_{\un e}{}^{\un b}\{G^{\ov a\un c\un d\un e}-\tfrac{1}{2}\tilde G^{\ov a\un e\un c\un d}\}\big)+F_{\un d}{}^{\ov a}{}_{\ov b}\big(G^{\un a\un b}{}_{\un e}\{6G^{\ov b\un d\un c\un e}+8\tilde G^{\ov b\un e\un c\un d}\}+G^{\ov b\un d\un b}G^{\un a\un c}\big)+G_{\un d\un e}\big(-4D^{\ov a}F_{\ov b}{}^{\un a\un d}G^{\ov b\un c\un b\un e}-4D^{\ov a}F_{\ov b}{}^{\un c\un d}G^{\ov b\un b\un a\un e}+4D^{\ov a}F_{\ov b}{}^{\un c\un e}G^{\ov b\un a\un b\un d}\big)+F^{\ov a}{}_{\un d\un e}\big(-2F^{\un a}{}_{\ov b\ov c}F^{\un c}G^{\un e\ov c\un b\ov b\un d}-\tfrac{3}{2}G_{\ov b}{}^{\un b\un d}\tilde G^{\ov b\un c\un a\un e}\big)+G^{\ov a}{}_{\un d\un e}\big(4F_{\ov b}{}^{\un a\un e}G^{\ov b\un b\un c\un d}+4F_{\ov b}{}^{\un b\un e}G^{\ov b\un c\un a\un d}\big)+4F^{\ov a\un a}{}_{\un d}G_{\ov b}{}^{\un b}{}_{\un e}G^{\ov b\un c\un d\un e}+4F^{\ov a\un c}{}_{\un d}G_{\ov b}{}^{\un a}{}_{\un e}G^{\ov b\un b\un d\un e}-16F^{\un a}{}_{\ov b\ov c}G^{\ov a}{}_{\un d}{}^{\un c}{}_{\un e}G^{\un d\ov c\un e\ov b\un b}-2F^{\un c}{}_{\ov b\ov c}G^{\ov a\ov c}{}_{\un d}{}^{\ov b\un b}G^{\un a\un d}+\tfrac{7}{2}F_{\ov b}{}^{\un c}{}_{\un d}G^{\ov b}{}_{\un e}{}^{\un b}G^{\ov a\un a\un d\un e}\big]$\allowbreak\ 
$+G_{\un a\un b}\big[F_{\un c\ov a\ov b}\big(F_{\ov c}{}^{\un b}{}_{\un d}\{F^{\un d\ov c}{}_{\ov d}\big[4G^{\un c\ov d\ov a\ov b\un a}-4G^{\un c\ov a\un a\ov b\ov d}\big]+F^{\un c}\big[-\tfrac{7}{16}G^{\un d\ov b\ov a\ov c\un a}-\tfrac{9}{16}G^{\un d\ov c\un a\ov b\ov a}\big]+F^{\un a\un c}{}_{\un e}G^{\un d\ov c\un e\ov b\ov a}+4F^{\un c\ov b}{}_{\ov d}G^{\un d\ov d\un a\ov c\ov a}\}+\tilde G_{\ov c}{}^{\un c\un a}{}_{\un d}\{-G^{\un b\ov b\ov a\ov c\un d}+\tfrac{9}{16}G^{\un d\ov b\ov a\ov c\un b}-G^{\un b\ov c\un d\ov b\ov a}+\tfrac{9}{16}G^{\un d\ov c\un b\ov b\ov a}\}+G^{\un b}{}_{\un d}\{-\tfrac{21}{64}D^{\un c}F^{\un d\ov a\ov b}F^{\un a}+\tfrac{1}{2}G^{\un d\ov b\ov a\un a\un c}-G^{\un c\ov b\un a\ov a\un d}-G^{\un d\ov a\un c\ov b\un a}\}+F^{\un b\un c}{}_{\un d}F_{\un e}\big[\tfrac{1}{4}G^{\un d\ov b\ov a\un e\un a}+\tfrac{3}{16}G^{\un a\ov b\un e\ov a\un d}\big]+F^{\un a}\{-\tfrac{9}{16}F^{\un c}{}_{\un d\un e}G^{\un d\ov b\un b\ov a\un e}-\tfrac{27}{64}D_{\un d}F^{\un d\ov a\ov b}G^{\un b\un c}\}+G^{\un c}{}_{\un d}\{\tfrac{1}{2}G^{\un b\ov b\ov a\un a\un d}-G^{\un d\ov b\un a\ov a\un b}\}-\tfrac{1}{4}F^{\un a\un c}{}_{\un d}F^{\un d}{}_{\un e\un f}G^{\un e\ov b\ov a\un f\un b}+\tfrac{9}{16}\tilde G_{\ov c}{}^{\un a\un c}{}_{\un d}G^{\un d\ov b\ov a\ov c\un b}-\tilde G_{\ov c\un d}{}^{\un a\un c}G^{\un b\ov b\ov a\ov c\un d}\big)+\tilde G_{\ov a}{}^{\un a}{}_{\un c\un d}\big(F_{\ov b}{}^{\un b\un d}\{-\tfrac{1}{4}F^{\un c}{}_{\un e\un f}D^{\un e}F^{\un f\ov a\ov b}+\tfrac{1}{4}D^{\un c}F_{\un e}{}^{\ov a\ov b}F^{\un e}+\tfrac{3}{4}D_{\un e}F^{\un e\ov a\ov b}F^{\un c}\}+F^{\ov a\un b}{}_{\un e}\{-\tfrac{3}{16}G^{\un c\un d\un e}-G^{\un e\un c\un d}\}+F^{\ov a\un c}{}_{\un e}\{-2G^{\un b\un d\un e}+G^{\un d\un b\un e}\}+F^{\un b}{}_{\ov b\ov c}\{-\tfrac{1}{4}G^{\un c\ov c\ov b\ov a\un d}-\tfrac{1}{4}G^{\un c\ov a\un d\ov c\ov b}\}+F_{\ov b}{}^{\un b}{}_{\un e}\{-\tfrac{1}{2}G^{\un c\ov a\un d\ov b\un e}+G^{\un c\ov b\un d\ov a\un e}\}-2F^{\un b\un d}{}_{\un e}G^{\ov a\un c\un e}-\tfrac{1}{2}D^{\un c}F_{\un e}{}^{\ov a}{}_{\ov b}\tilde G^{\ov b\un b\un d\un e}\big)+F^{\un a}{}_{\un c\un d}\big(F^{\un c}\{F_{\un e}\big[-G^{\un b\un e\un d}+\tfrac{1}{2}G^{\un e\un b\un d}\big]-\tfrac{3}{4}F^{\un b}{}_{\un e\un f}G^{\un e\un f\un d}-\tfrac{3}{8}D_{\un e}F^{\un b\un e}{}_{\un f}G^{\un d\un f}\}+G^{\un b}{}_{\un e}\{\tfrac{5}{64}G^{\un c\un d\un e}-\tfrac{21}{64}G^{\un c\un e\un d}\}+G^{\un d}{}_{\un e}\{-\tfrac{1}{8}F^{\un c}{}_{\un f\un g}D^{\un f}F^{\un b\un e\un g}-\tfrac{7}{32}G^{\un c\un b\un e}\}-\tfrac{1}{2}G^{\un c}{}_{\un e}G^{\un e\un b\un d}\big)+\tilde G_{\ov a\un c}{}^{\un a}{}_{\un d}\big(F^{\ov a\un b}{}_{\un e}\{G^{\un e\un c\un d}-G^{\un e\un d\un c}\}-\tfrac{1}{2}F^{\ov a\un c}{}_{\un e}G^{\un e\un b\un d}+\tfrac{3}{4}F^{\un b\un c}{}_{\un e}G^{\ov a\un e\un d}+F^{\un b\un d}{}_{\un e}G^{\ov a\un e\un c}+\tfrac{3}{8}D^{\ov a}F^{\un b\un c}{}_{\un e}G^{\un d\un e}\big)+F_{\un c}\big(F^{\un b}{}_{\un d\un e}\{-\tfrac{1}{2}F^{\un a}{}_{\ov a\ov b}G^{\un d\ov b\un c\ov a\un e}-\tfrac{1}{8}D^{\un d}F^{\un a\un c}{}_{\un f}G^{\un e\un f}\}+G^{\un b}{}_{\un d}\{-\tfrac{11}{64}G^{\un d\un a\un c}-\tfrac{5}{64}G^{\un d\un c\un a}\}\big)+G_{\un c\un d}\big(F^{\un a}\{-\tfrac{7}{32}G^{\un c\un b\un d}-\tfrac{9}{32}G^{\un c\un d\un b}\}-F_{\ov a}{}^{\un b}{}_{\un e}F^{\ov a\un d}{}_{\un f}D^{\un e}F^{\un a\un c\un f}\big)+F_{\ov a\un c\un d}\tilde G^{\ov a\un b\un a}{}_{\un e}G^{\un d\un e\un c}\big]$\allowbreak\ 
$+F_{\un a\ov a\ov b}\big[F_{\un b}\big(F_{\ov c\un c\un d}\{-\tfrac{1}{2}\tilde G^{\ov c\un a\un d}{}_{\un e}G^{\un e\ov b\un b\ov a\un c}-\tilde G^{\ov c\un b\un a}{}_{\un e}G^{\un d\ov b\un e\ov a\un c}-\tilde G^{\ov c}{}_{\un e}{}^{\un b\un d}G^{\un a\ov b\un e\ov a\un c}\}+F_{\un c}\{-4G_{\ov c}{}^{\ov b\un b\ov a}{}_{\un d}\tilde G^{\ov c\un d\un a\un c}-2\tilde G^{\ov b\ov a\un b}{}_{\ov c\un d}\tilde G^{\ov c\un a\un c\un d}\}+\tfrac{1}{2}F_{\un c\ov c\ov d}\tilde G^{\ov a\un c\un a}{}_{\un d}G^{\un d\ov b\un b\ov d\ov c}\big)+F_{\un b\ov c\ov d}\tilde G^{\ov a\un b}{}_{\un c\un d}\{\tfrac{1}{2}F^{\un a\ov b}{}_{\ov e}G^{\un c\ov e\un d\ov d\ov c}+\tfrac{1}{2}F^{\un a\un d}{}_{\un e}G^{\un c\ov b\un e\ov d\ov c}\}\big]$
\end{flushleft}

\paragraph*{Terms with 8 fluxes and 0 derivatives (277 terms).}\nopagebreak
\begin{flushleft}\scriptsize
$G_{\ov a\un a\ov b\un b}\big[G_{\ov c\un c\ov d\un d}\big(F^{\un a\un c}{}_{\un e}\{F^{\un d\ov a\ov d}\big[-20G^{\ov b\un b\ov c\un e}+16G^{\ov b\un e\ov c\un b}\big]+F_{\un f}{}^{\ov c\ov d}\big[-4F^{\un b\un d\un f}F^{\un e\ov a\ov b}-2F^{\un b\un e\un f}F^{\un d\ov a\ov b}\big]+8F^{\un b\ov c\ov d}G^{\ov a\un e\ov b\un d}+32F^{\un e\ov a\ov d}G^{\ov b\un d\ov c\un b}\}+F^{\un b\ov c\ov d}\{F^{\ov a\un d}{}_{\un e}\big[-8G^{\ov b\un a\un c\un e}+16\tilde G^{\ov b\un c\un a\un e}\big]-8F^{\un a\ov a}{}_{\ov e}G^{\ov b\un c\ov e\un d}-8F^{\un c\ov a}{}_{\ov e}G^{\ov b\un a\ov e\un d}-F^{\un d\ov a\ov b}F^{\un a}F^{\un c}\}+F^{\un c\ov b\ov c}\{-F^{\un a\ov a\ov d}G^{\un b\un d}+20F^{\un a\ov a}{}_{\ov e}G^{\ov d\un b\ov e\un d}+32F^{\un a\un d}{}_{\un e}G^{\ov a\un e\ov d\un b}+16F^{\un a}{}_{\un e\un f}F^{\un b\un d\un e}F^{\un f\ov a\ov d}+4F^{\un d\ov a\ov d}F^{\un a}F^{\un b}\}+F^{\un a\un b}{}_{\un e}\{F^{\un d\ov a\ov d}\big[-48G^{\ov b\un c\ov c\un e}+28G^{\ov b\un e\ov c\un c}\big]-32F^{\un e\ov a\ov d}G^{\ov b\un c\ov c\un d}\}+F_{\un e}{}^{\ov c\ov d}\{F^{\un b\un c\un e}\big[-10G^{\ov a\un a\ov b\un d}+10G^{\ov a\un d\ov b\un a}\big]+12F^{\ov a\un a\un d}G^{\ov b\un b\un c\un e}\}+G^{\ov c\ov d\ov b\un a}\{16G^{\ov a\un d\un b\un c}+4\tilde G^{\ov a\un b\un c\un d}+16\tilde G^{\ov a\un c\un b\un d}\}+F^{\ov b\un b\un d}\{8F^{\un c\ov c}{}_{\ov e}G^{\ov d\ov e\ov a\un a}-8F^{\un c\ov d}{}_{\ov e}G^{\ov c\ov e\ov a\un a}\}+G^{\ov a\un a\ov d\un b}\{16G^{\ov b\un c\ov c\un d}-4G^{\ov b\un d\ov c\un c}\}+G^{\ov a\un d\ov b\un a}\{-3G^{\ov c\un b\ov d\un c}+6G^{\ov c\un c\ov d\un b}\}-16F^{\un a\un d}{}_{\un e}F^{\un b\ov a\ov d}G^{\ov b\un c\ov c\un e}-28F^{\un c\ov c}{}_{\ov e}F^{\un d\ov a\ov d}G^{\ov b\un a\ov e\un b}-2G^{\ov c\ov d\ov a\un a}\tilde G^{\ov b\un b\un c\un d}-16G^{\ov c\ov d\ov a\un d}G^{\ov b\un a\un b\un c}-16G^{\ov c\ov d\ov b\un b}\tilde G^{\ov a\un c\un a\un d}+8G^{\ov c\ov d\ov b\un d}G^{\ov a\un a\un b\un c}-3G^{\ov a\un a\ov b\un d}G^{\ov c\un c\ov d\un b}-6G^{\ov a\un a\ov c\un c}G^{\ov b\un b\ov d\un d}-24G^{\ov a\un a\ov d\un c}G^{\ov b\un d\ov c\un b}+16G^{\ov a\un d\ov d\un b}G^{\ov b\un c\ov c\un a}-16G^{\ov a\un d\ov d\un c}G^{\ov b\un a\ov c\un b}\big)+G_{\un c\un d}\big(F^{\un b\un d}{}_{\un e}\{F^{\un a\ov a}{}_{\ov c}\big[4G^{\ov b\un c\ov c\un e}-8G^{\ov b\un e\ov c\un c}\big]+F^{\un a\un e}{}_{\un f}\big[2F^{\un c\un f}{}_{\un g}F^{\un g\ov a\ov b}+8G^{\ov a\un f\ov b\un c}\big]+F^{\un c\ov a}{}_{\ov c}\big[8G^{\ov b\un a\ov c\un e}+4G^{\ov b\un e\ov c\un a}\big]+F^{\un c\un e}{}_{\un f}\big[-2G^{\ov a\un a\ov b\un f}+2G^{\ov a\un f\ov b\un a}\big]+F^{\un a}\big[-2F^{\un c\ov a\ov b}F^{\un e}+F^{\un e\ov a\ov b}F^{\un c}\big]-2F^{\un a\un c}{}_{\un f}G^{\ov a\un f\ov b\un e}\}+F^{\un a\un c}{}_{\un e}\{-F^{\un b}{}_{\un f\un g}F^{\un d\un e\un f}F^{\un g\ov a\ov b}-F^{\un d\ov a\ov b}G^{\un b\un e}+F^{\un e\ov a\ov b}G^{\un b\un d}\}+\tilde G^{\ov a\un d\un a}{}_{\un e}\{8G^{\ov b\un b\un c\un e}+8G^{\ov b\un e\un b\un c}+4\tilde G^{\ov b\un c\un b\un e}\}+F^{\un c\ov a\ov b}\{F^{\un d}{}_{\ov c\ov d}G^{\ov c\un b\ov d\un a}+2F_{\ov c}{}^{\un b}{}_{\un e}G^{\ov c\un d\un a\un e}\}+F_{\ov c}{}^{\un b\un d}\{-3F^{\un a\ov a}{}_{\ov d}G^{\ov b\ov d\ov c\un c}+3F^{\un a\ov b}{}_{\ov d}G^{\ov a\ov d\ov c\un c}\}+F^{\un a}F^{\un c}\big[-2G^{\ov a\un b\ov b\un d}+2G^{\ov a\un d\ov b\un b}\big]+G^{\ov a\ov b}{}_{\ov c}{}^{\un b}\{-2G^{\ov c\un c\un a\un d}-2\tilde G^{\ov c\un d\un a\un c}\}+G^{\un b\un d}\{-\tfrac{1}{2}G^{\ov a\un a\ov b\un c}+\tfrac{1}{2}G^{\ov a\un c\ov b\un a}\}-4F^{\ov a\un a\un d}F_{\un e}{}^{\ov b}{}_{\ov c}G^{\ov c\un e\un b\un c}+2F^{\un d\ov a\ov b}F_{\ov c}{}^{\un b}{}_{\un e}\tilde G^{\ov c\un a\un c\un e}+8F_{\un e}{}^{\ov a}{}_{\ov c}F^{\ov c\un d\un e}G^{\ov b\un a\un b\un c}-\tfrac{1}{4}G^{\ov a\un d\ov b\un c}G^{\un a\un b}-4G^{\ov a\un d}{}_{\ov c}{}^{\un b}G^{\ov b\un a\ov c\un c}+4G^{\ov a\un d}{}_{\ov c}{}^{\un c}G^{\ov b\un a\ov c\un b}+3G^{\ov a\un a\un d}{}_{\un e}G^{\ov b\un b\un c\un e}+8G^{\ov a}{}_{\un e}{}^{\un b\un d}\tilde G^{\ov b\un c\un a\un e}-4G^{\ov b\un a\un d}{}_{\un e}\tilde G^{\ov a\un c\un b\un e}\big)+F_{\un c}\big(F^{\un a}\{F_{\un d}{}^{\ov a}{}_{\ov c}\big[F^{\un b\un c}{}_{\un e}\big(-4G^{\ov b\un d\ov c\un e}+8G^{\ov b\un e\ov c\un d}\big)+F^{\un d\ov c}{}_{\ov d}\big(-2G^{\ov b\un b\ov d\un c}+12G^{\ov b\un c\ov d\un b}\big)-4F^{\un b\un d}{}_{\un e}G^{\ov b\un e\ov c\un c}\big]+F^{\un b}{}_{\un d\un e}\big[-4F^{\un c\ov a}{}_{\ov c}G^{\ov b\un d\ov c\un e}+4F^{\un c\un d}{}_{\un f}G^{\ov a\un f\ov b\un e}\big]+F_{\un d}{}^{\ov b}{}_{\ov c}\big[-2F^{\un b\un c}{}_{\un e}G^{\ov a\un e\ov c\un d}+2F^{\un c\ov a}{}_{\ov d}G^{\ov c\un d\ov d\un b}\big]+F_{\ov c}{}^{\un b}{}_{\un d}\big[-2F^{\ov c\un d}{}_{\un e}G^{\ov a\un e\ov b\un c}+2F_{\un e}{}^{\ov a\ov b}\tilde G^{\ov c\un e\un c\un d}\big]+G^{\un b}{}_{\un d}\big[G^{\ov a\un c\ov b\un d}-G^{\ov a\un d\ov b\un c}\big]-6F^{\un b\ov a}{}_{\ov c}F^{\un c}{}_{\un d\un e}G^{\ov b\un e\ov c\un d}+4G_{\ov c\ov d}{}^{\ov a\un b}G^{\ov c\ov d\ov b\un c}-2G_{\ov c\ov d}{}^{\ov a\un c}G^{\ov c\ov d\ov b\un b}+4G^{\ov a\un b}{}_{\ov c\un d}G^{\ov b\un d\ov c\un c}-4G^{\ov a\un c}{}_{\ov c\un d}G^{\ov b\un d\ov c\un b}+4G^{\ov a}{}_{\un d\ov c}{}^{\un b}G^{\ov b\un c\ov c\un d}\}+F_{\un d}\{F_{\ov c}{}^{\un b\un d}\big[F_{\un e}{}^{\ov a\ov b}\big(4G^{\ov c\un c\un a\un e}-4G^{\ov c\un e\un a\un c}\big)+4F^{\un a\ov a}{}_{\ov d}G^{\ov b\ov d\ov c\un c}-4F^{\un a\ov b}{}_{\ov d}G^{\ov a\ov d\ov c\un c}\big]+G^{\ov a\ov b}{}_{\ov c}{}^{\un c}\big[-4\tilde G^{\ov c\un a\un b\un d}+2\tilde G^{\ov c\un d\un a\un b}\big]+2F^{\un a\un c}{}_{\un e}F^{\un b\un d}{}_{\un f}G^{\ov a\un e\ov b\un f}-F^{\un a\un d}{}_{\un e}F^{\un e\ov a\ov b}G^{\un b\un c}-4F^{\un d\ov a\ov b}F_{\ov c}{}^{\un b}{}_{\un e}G^{\ov c\un c\un a\un e}\}+4F^{\un b}G^{\ov a\ov b}{}_{\ov c\un d}G^{\ov c\un d\un a\un c}\big)+G^{\ov a}{}_{\ov c\ov d\un c}\big(F_{\un d}{}^{\ov c}{}_{\ov e}\{F^{\ov d\un b\un c}\big[-40G^{\ov b\un a\ov e\un d}+16G^{\ov b\un d\ov e\un a}\big]+16F^{\un a\un b\un d}G^{\ov b\ov e\ov d\un c}-12F^{\un d\ov b\ov e}\tilde G^{\ov d\un c\un a\un b}\}+G^{\ov b\un b\ov c}{}_{\un d}\{-12G^{\ov d\un c\un a\un d}+24G^{\ov d\un d\un a\un c}-24\tilde G^{\ov d\un a\un c\un d}-2\tilde G^{\ov d\un c\un a\un d}\}+G^{\ov b}{}_{\un d}{}^{\ov c\un b}\{-12G^{\ov d\un d\un a\un c}+12\tilde G^{\ov d\un a\un c\un d}+4\tilde G^{\ov d\un c\un a\un d}\}+F^{\un a\ov b\ov c}\{-6F^{\ov d\un b}{}_{\un d}F_{\ov e}{}^{\un c}{}_{\un e}F^{\ov e\un d\un e}-4F^{\un b}{}_{\ov e\ov f}G^{\ov e\ov f\ov d\un c}\}+F^{\un a\un b}{}_{\un d}\{-16F^{\ov d\un c}{}_{\un e}G^{\ov b\un d\ov c\un e}-4F_{\un e}{}^{\ov b\ov c}\tilde G^{\ov d\un c\un d\un e}\}+G^{\ov b\ov c\ov d\un c}\{-2F^{\un a}F^{\un b}+2G^{\un a\un b}\}+G^{\ov c}{}_{\ov e}{}^{\ov d\un c}\{16G^{\ov b\un a\ov e\un b}-8G^{\ov b\un b\ov e\un a}\}+G^{\ov b}{}_{\un d}{}^{\ov c\un a}\{12G^{\ov d\un c\un b\un d}+10\tilde G^{\ov d\un c\un b\un d}\}+2F^{\ov d\un b\un c}F_{\un d}{}^{\ov b\ov c}G^{\un a\un d}+4F^{\un a}{}_{\ov e\ov f}F^{\un b\ov b\ov c}G^{\ov e\ov f\ov d\un c}+12G^{\ov b}{}_{\ov e}{}^{\ov d\un c}G^{\ov c\un a\ov e\un b}+24G^{\ov b\un a\ov c}{}_{\un d}G^{\ov d\un c\un b\un d}\big)+G_{\ov c\un c}{}^{\un a}{}_{\un d}\big(F_{\un e}{}^{\ov a\ov b}\{F^{\un b\un e}{}_{\un f}\big[2G^{\ov c\un c\un d\un f}-4\tilde G^{\ov c\un f\un c\un d}\big]-8F^{\un c\un e}{}_{\un f}G^{\ov c\un f\un b\un d}+16F^{\un d\un e}{}_{\un f}\tilde G^{\ov c\un b\un c\un f}\}+F^{\ov c\un d}{}_{\un e}\{-24F^{\un b\ov a}{}_{\ov d}G^{\ov b\un c\ov d\un e}-4F^{\un c\ov a\ov b}G^{\un b\un e}-12F^{\un c\ov a}{}_{\ov d}G^{\ov b\un b\ov d\un e}\}+G^{\ov a\un b\ov b}{}_{\un e}\{6G^{\ov c\un c\un d\un e}-12G^{\ov c\un d\un c\un e}-12\tilde G^{\ov c\un e\un c\un d}\}+G^{\ov a}{}_{\un e}{}^{\ov b\un b}\{-6G^{\ov c\un c\un d\un e}+12G^{\ov c\un d\un c\un e}+12\tilde G^{\ov c\un e\un c\un d}\}+F^{\un c\ov a\ov b}\{-8F^{\ov c\un b}{}_{\un e}F_{\ov d}{}^{\un d}{}_{\un f}F^{\ov d\un e\un f}-16F_{\un e}{}^{\ov c}{}_{\ov d}G^{\ov d\un e\un b\un d}\}+F^{\un d\ov a\ov b}\{2F^{\un b}{}_{\ov d\ov e}G^{\ov d\ov e\ov c\un c}-16F_{\un e}{}^{\ov c}{}_{\ov d}\tilde G^{\ov d\un b\un c\un e}\}+G^{\ov a\ov b\ov c\un c}\{8F_{\ov d}{}^{\un b}{}_{\un e}F^{\ov d\un d\un e}-4G^{\un b\un d}\}+G^{\ov a\un c\ov b}{}_{\un e}\{8G^{\ov c\un b\un d\un e}+8G^{\ov c\un e\un b\un d}\}\big)+F_{\un c\ov c\ov d}\big(F^{\un c\ov a\ov d}\{-24F^{\un a\un b}{}_{\un d}F^{\un d}{}_{\un e\un f}G^{\ov b\un f\ov c\un e}-12G^{\ov b\ov c}{}_{\ov e\un d}\tilde G^{\ov e\un a\un b\un d}+8G^{\ov b\un a\ov c}{}_{\un d}G^{\un b\un d}\}+F_{\un d}{}^{\ov a\ov b}\{2F^{\un a\un d}{}_{\un e}F^{\un c\un e}{}_{\un f}G^{\ov c\un b\ov d\un f}+3G^{\ov c\ov d}{}_{\ov e}{}^{\un a}\tilde G^{\ov e\un c\un b\un d}+8G^{\ov d\un c\un d}{}_{\un e}\tilde G^{\ov c\un a\un b\un e}\}+F_{\un d}{}^{\ov a}{}_{\ov e}\{G^{\ov c\ov d\ov b\un a}\big[4G^{\ov e\un b\un c\un d}+8G^{\ov e\un d\un b\un c}\big]-8G^{\ov c\ov d\ov b\un b}\tilde G^{\ov e\un c\un a\un d}\}+F^{\un a\ov a}{}_{\ov e}\{6F^{\un c\ov b\ov c}F_{\ov f}{}^{\un b}{}_{\un d}G^{\ov d\ov e\ov f\un d}+2G^{\ov c\ov d\ov b}{}_{\un d}G^{\ov e\un b\un c\un d}\}+F^{\un c}{}_{\ov e\ov f}\{\tfrac{1}{2}G^{\ov c\ov d\ov a\un a}G^{\ov e\ov f\ov b\un b}-G^{\ov c\ov d\ov b\un a}G^{\ov e\ov f\ov a\un b}\}+24F^{\ov d\un c}{}_{\un d}G^{\ov a\un d\ov b}{}_{\un e}\tilde G^{\ov c\un a\un b\un e}-3F^{\un a\un b\un c}G^{\ov a\ov b}{}_{\ov e\un d}G^{\ov c\ov d\ov e\un d}+14F_{\un d}{}^{\ov b}{}_{\ov e}G^{\ov a\un a\ov d\un c}G^{\ov c\un b\ov e\un d}\big)+G^{\ov a}{}_{\un c}{}^{\ov b}{}_{\un d}\big(\tilde G_{\ov c}{}^{\un a\un b}{}_{\un e}\{-16G^{\ov c\un c\un d\un e}+16G^{\ov c\un d\un c\un e}+8\tilde G^{\ov c\un c\un d\un e}-8\tilde G^{\ov c\un d\un c\un e}-8\tilde G^{\ov c\un e\un c\un d}\}+G_{\ov c\un e}{}^{\un a\un b}\{4G^{\ov c\un e\un c\un d}+16\tilde G^{\ov c\un d\un c\un e}\}+\tilde G_{\ov c\un e}{}^{\un a\un c}\{4G^{\ov c\un e\un b\un d}+2\tilde G^{\ov c\un e\un b\un d}\}-12F^{\un b\un d}{}_{\un e}F_{\ov c}{}^{\un c}{}_{\un f}\tilde G^{\ov c\un a\un e\un f}-8G_{\ov c}{}^{\un b\un a}{}_{\un e}\tilde G^{\ov c\un e\un c\un d}+\tfrac{1}{4}G^{\un a\un d}G^{\un b\un c}\big)+G_{\ov c\ov d\ov e\un c}\big(G^{\ov c\ov d\ov e}{}_{\un d}\{-F^{\ov a\un a\un c}F^{\ov b\un b\un d}+2F^{\ov a\un b\un d}F^{\ov b\un a\un c}\}+24F^{\un a\ov a\ov d}F_{\un d}{}^{\ov b\ov c}G^{\ov e\un c\un b\un d}-14F^{\un a\ov a}{}_{\ov f}F^{\un b\ov b\ov c}G^{\ov d\ov f\ov e\un c}+F^{\un b\ov c\ov d}F_{\un d}{}^{\ov a\ov b}\tilde G^{\ov e\un c\un a\un d}+4F^{\un b\ov c}{}_{\ov f}F^{\un c\ov b\ov e}G^{\ov d\ov f\ov a\un a}+16F^{\un b\ov d}{}_{\ov f}F^{\un c\ov a\ov e}G^{\ov c\ov f\ov b\un a}-2G^{\ov a\ov b\ov e\un b}G^{\ov c\un c\ov d\un a}+3G^{\ov a\ov b\ov e\un c}G^{\ov c\un a\ov d\un b}+3G^{\ov c\ov d\ov a\un a}G^{\ov b\un b\ov e\un c}-4G^{\ov c\ov d\ov a\un c}G^{\ov b\un a\ov e\un b}\big)+G^{\ov b}{}_{\un c\ov c\un d}\big(F^{\un a\un b}{}_{\un e}\{F^{\un c\un d}{}_{\un f}\big[16G^{\ov a\un e\ov c\un f}-16G^{\ov a\un f\ov c\un e}\big]+8F^{\un d\un e}{}_{\un f}G^{\ov a\un c\ov c\un f}\}+F_{\un e}{}^{\ov a\ov c}\{-4F^{\un a\un c\un e}G^{\un b\un d}+4F^{\un a\un d\un e}G^{\un b\un c}+16F^{\un a}{}_{\un f\un g}F^{\un b\un c\un g}F^{\un d\un e\un f}\}+G^{\ov a\un a}{}_{\ov d}{}^{\un c}\{-32G^{\ov c\un b\ov d\un d}+8G^{\ov c\un d\ov d\un b}\}+16F^{\un a\un d}{}_{\un e}F^{\un e\ov a}{}_{\ov d}G^{\ov c\un c\ov d\un b}-32F^{\un a}{}_{\un e\un f}F^{\un b\un d\un e}G^{\ov a\un f\ov c\un c}\big)+F_{\ov c\un c\un d}\big(F^{\ov c\un c}{}_{\un e}\{6F^{\un a\ov a}{}_{\ov d}F_{\ov e}{}^{\un b\un e}G^{\ov b\ov d\ov e\un d}+2G^{\ov a\ov b}{}_{\ov d}{}^{\un d}\tilde G^{\ov d\un e\un a\un b}\}+F_{\ov d}{}^{\un b\un c}G^{\ov a\ov b\ov d}{}_{\un e}\big[4G^{\ov c\un a\un d\un e}-4\tilde G^{\ov c\un e\un a\un d}\big]-4F_{\un e}{}^{\ov a\ov b}\tilde G^{\ov c\un a\un d\un e}G^{\un b\un c}\big)+G_{\ov c\ov d}{}^{\ov a}{}_{\un c}\big(-2G^{\ov c\ov d\ov b\un a}G^{\un b\un c}+\tfrac{1}{2}G^{\ov c\ov d\ov b\un c}G^{\un a\un b}+8G^{\ov c\ov d}{}_{\ov e}{}^{\un b}G^{\ov b\un a\ov e\un c}+16G^{\ov d}{}_{\ov e}{}^{\ov b\un a}G^{\ov c\un c\ov e\un b}\big)+G^{\ov a}{}_{\un c\ov c\un d}\big(16F^{\un a\un c\un d}F_{\un e}{}^{\ov b}{}_{\ov d}G^{\ov c\un b\ov d\un e}-2G^{\ov b\un a\ov c\un c}G^{\un b\un d}+8G^{\ov b\un a}{}_{\ov d}{}^{\un c}G^{\ov c\un b\ov d\un d}-3G^{\ov b\un b\ov c\un d}G^{\un a\un c}\big)+F_{\un c}{}^{\ov a}{}_{\ov c}\big(12F^{\un a\un b}{}_{\un d}G^{\ov b\ov c}{}_{\ov d\un e}G^{\ov d\un d\un c\un e}-2F_{\un d}{}^{\ov b}{}_{\ov d}G^{\ov c\un b\ov d\un d}G^{\un a\un c}\big)+G^{\un b}{}_{\un c}\big(-2G^{\ov a\ov b}{}_{\ov c\un d}\tilde G^{\ov c\un d\un a\un c}+G_{\ov c\ov d}{}^{\ov a\un a}G^{\ov c\ov d\ov b\un c}\big)+24G^{\ov b}{}_{\ov c\ov d\un c}G^{\ov a}{}_{\un d}{}^{\ov c\un b}\tilde G^{\ov d\un a\un c\un d}\big]$\allowbreak\ 
$+G_{\un a\un b}\big[G_{\ov a\un c}{}^{\un a}{}_{\un d}\big(F^{\ov a\un b}{}_{\un e}\{F_{\ov b}{}^{\un d}{}_{\un f}\big[4G^{\ov b\un e\un c\un f}-4G^{\ov b\un f\un c\un e}+4\tilde G^{\ov b\un c\un e\un f}-2\tilde G^{\ov b\un f\un c\un e}\big]+F_{\ov b}{}^{\un e}{}_{\un f}\big[2G^{\ov b\un c\un d\un f}+2\tilde G^{\ov b\un d\un c\un f}\big]+2F^{\un c\un d}{}_{\un f}G^{\un e\un f}\}+F_{\un e}\{F^{\un c}\big[-G^{\ov a\un e\un b\un d}+\tilde G^{\ov a\un b\un d\un e}\big]+F^{\un d}\big[-G^{\ov a\un c\un b\un e}-2\tilde G^{\ov a\un b\un c\un e}\big]\}+F_{\un e}{}^{\ov a}{}_{\ov b}\{F^{\un c\un e}{}_{\un f}\big[4G^{\ov b\un f\un b\un d}-4\tilde G^{\ov b\un b\un d\un f}\big]+4F^{\un e\ov b}{}_{\ov c}G^{\ov c\un d\un b\un c}\}+F_{\ov b}{}^{\un d}{}_{\un e}\{2F^{\ov b\un e}{}_{\un f}G^{\ov a\un c\un b\un f}-8F_{\ov c}{}^{\un b\un c}G^{\ov a\ov c\ov b\un e}\}+G^{\un b}{}_{\un e}\{-\tfrac{1}{2}G^{\ov a\un c\un d\un e}+\tilde G^{\ov a\un e\un c\un d}\}-F^{\ov a\un d}{}_{\un e}F^{\un b\un c}{}_{\un f}G^{\un e\un f}+\tfrac{1}{2}G^{\ov a\un c\un b}{}_{\un e}G^{\un d\un e}\big)+G_{\un c\un d}\big(F^{\un a\un c}{}_{\un e}\{F^{\un b\un d}{}_{\un f}\big[\tfrac{1}{4}F^{\un e}F^{\un f}-\tfrac{1}{12}G^{\un e\un f}\big]+\tfrac{1}{4}F^{\un b\un e}{}_{\un f}G^{\un d\un f}\}-F^{\un b\un c}{}_{\un e}F_{\ov a}{}^{\un d}{}_{\un f}\tilde G^{\ov a\un a\un e\un f}+\tfrac{1}{4}F^{\un a}F^{\un c}G^{\un b\un d}+G_{\ov a}{}^{\un b\un c}{}_{\un e}\tilde G^{\ov a\un d\un a\un e}+\tfrac{1}{2}\tilde G_{\ov a}{}^{\un c\un a}{}_{\un e}\tilde G^{\ov a\un d\un b\un e}+\tfrac{1}{4}\tilde G_{\ov a\un e}{}^{\un a\un c}\tilde G^{\ov a\un e\un b\un d}\big)+G_{\ov a\ov b\ov c\un c}\big(F^{\un a}{}_{\un d\un e}F^{\un e\ov a\ov b}G^{\ov c\un c\un b\un d}+\tfrac{1}{4}F^{\un a}{}_{\ov d\ov e}F^{\un b\ov a\ov b}G^{\ov d\ov e\ov c\un c}-F^{\un a}F^{\un c}G^{\ov a\ov b\ov c\un b}+\tfrac{1}{4}G^{\ov a\ov b\ov c\un a}G^{\un b\un c}\big)\big]$\allowbreak\ 
$+G_{\ov a\ov b\ov c\un a}\big[G_{\ov d\ov e\ov f\un b}\big(4F^{\ov c\un a}{}_{\un c}F^{\un b\ov b\ov f}G^{\ov d\ov e\ov a\un c}+F^{\ov f\un a\un b}F_{\un c}{}^{\ov d\ov e}G^{\ov a\ov b\ov c\un c}-\tfrac{1}{2}G^{\ov a\ov b\ov c\un b}G^{\ov d\ov e\ov f\un a}-\tfrac{1}{4}G^{\ov a\ov b\ov f\un a}G^{\ov d\ov e\ov c\un b}-\tfrac{1}{4}G^{\ov a\ov b\ov f\un b}G^{\ov d\ov e\ov c\un a}+4G^{\ov a\ov e\ov f\un b}G^{\ov b\ov d\ov c\un a}-2G^{\ov a\ov f\ov c\un a}G^{\ov d\ov e\ov b\un b}\big)+F_{\ov d}{}^{\un a}{}_{\un b}\big(F^{\ov d}{}_{\un c\un d}G^{\ov a\ov b\ov c\un c}\big[F_{\ov e}{}^{\un b}{}_{\un e}F^{\ov e\un d\un e}+F^{\un b}F^{\un d}\big]+F_{\un c}{}^{\ov a}{}_{\ov e}G^{\ov b\ov e\ov c}{}_{\un d}\big[-8G^{\ov d\un b\un c\un d}-4\tilde G^{\ov d\un b\un c\un d}\big]+\tfrac{1}{2}F^{\ov d\un b}{}_{\un c}F_{\un d}{}^{\ov a\ov b}F^{\un d}{}_{\ov e\ov f}G^{\ov e\ov f\ov c\un c}\big)+G^{\ov a}{}_{\ov d\ov e\un b}\big(G^{\ov b\ov d\ov c}{}_{\un c}\{8G^{\ov e\un c\un a\un b}-8\tilde G^{\ov e\un a\un b\un c}\}+G^{\ov b\ov d\ov e}{}_{\un c}\{4G^{\ov c\un a\un b\un c}+2\tilde G^{\ov c\un a\un b\un c}\}+4G^{\ov b}{}_{\ov f}{}^{\ov e\un b}G^{\ov d\ov f\ov c\un a}\big)+G_{\ov d\ov e}{}^{\ov a}{}_{\un b}\big(G^{\ov d\ov e\ov b}{}_{\un c}\{2G^{\ov c\un a\un b\un c}+\tilde G^{\ov c\un a\un b\un c}\}-8F^{\ov c\un a\un b}F_{\un c}{}^{\ov e}{}_{\ov f}G^{\ov d\ov f\ov b\un c}+8G^{\ov d}{}_{\ov f}{}^{\ov b\un b}G^{\ov e\ov f\ov c\un a}\big)+G^{\ov a\ov b\ov c}{}_{\un b}G_{\ov d\un c}{}^{\un a}{}_{\un d}\{-G^{\ov d\un c\un b\un d}-2\tilde G^{\ov d\un b\un c\un d}\}+G_{\ov d\ov e}{}^{\ov c}{}_{\un b}\big(-\tfrac{1}{2}F_{\un c}{}^{\ov a\ov b}F^{\un c\ov d\ov e}F^{\un a}F^{\un b}+\tfrac{1}{2}G^{\ov a\ov b}{}_{\ov f}{}^{\un b}G^{\ov d\ov e\ov f\un a}\big)\big]$
\end{flushleft}

}

\section{Expansion of the extended frame and fluxes}
\label{app:blocks}

This appendix contains the terms of order $b^{2}$ of the gauge-invariant contractions of section \ref{sec:fluxexp}. We use the notation of appendix \ref{app:gs3}: $F$ denotes the components of the fluxes of the double space, each flat derivative acts on the object immediately to its right, the first occurrence of a contracted label is written down and the second up, the bilinears $G$ are the ones defined in \eqref{Gdefs}, and common factors are extracted with the bracket convention described below \eqref{Gdefs}. The superscript counts the derivatives, as in section \ref{sec:fluxexp}, and each expression below is given without its power of $b$. In terms of the bilinears, the first terms of \eqref{blocks1} are $\chi^{(2)}_{\un a\un b}=-\frac b2\,G_{\un a\un b}$ and $\big[D_{C}\cE_{\tilde\mu\un a}\,\cE^{\tilde\mu}{}_{\un b}\big]^{(3)}=\frac b2\,G_{C\un a\un b}$. Together with \eqref{chiexp3}--\eqref{PiPi}, the expressions below determine the extended frame and the fluxes $F^{(5)}$ of \eqref{fluxnum}, and the square of the internal components with six derivatives, and hence $\cR^{(1,0)}$ and $\cR^{(2,0)}$.

\paragraph*{The matrix $\chi_{\un a\un b}$ (13 terms).} $-b^{-2}\,\chi^{(4)}_{\un a\un b}=$\nopagebreak
\begin{flushleft}\scriptsize
$G_{\ov a\un a\ov b\un d}\big[\tfrac{1}{2}F_{\un b}{}^{\un d}{}_{\un e}F^{\un e\ov a\ov b}-\tfrac{1}{2}D_{\un b}F^{\un d\ov a\ov b}+D^{\un d}F_{\un b}{}^{\ov a\ov b}-G^{\ov a}{}_{\un b}{}^{\ov b\un d}+G^{\ov a\un d\ov b}{}_{\un b}\big]$\allowbreak\ 
$+G_{\ov a\un b\ov b\un d}\big[\tfrac{1}{2}F_{\un a}{}^{\un d}{}_{\un e}F^{\un e\ov a\ov b}-\tfrac{1}{2}D_{\un a}F^{\un d\ov a\ov b}+D^{\un d}F_{\un a}{}^{\ov a\ov b}\big]$\allowbreak\ 
$+D_{\ov a}F_{\un b\ov b\ov c}\big[\tfrac{1}{2}D^{\ov a}F_{\un a}{}^{\ov b\ov c}-\tfrac{1}{2}G^{\ov b\ov c\ov a}{}_{\un a}\big]$\allowbreak\ 
$-\tfrac{1}{2}F_{\ov a\un b\un d}G^{\ov a}{}_{\un a}{}^{\un d}$\allowbreak\ 
$+\tfrac{1}{2}G_{\ov a\ov b\ov c\un a}G^{\ov a\ov b\ov c}{}_{\un b}$\allowbreak\ 
$-\tfrac{1}{4}G_{\un a\un d}G_{\un b}{}^{\un d}$
\end{flushleft}

\paragraph*{The contraction $D_{\un c}\cE_{\tilde\mu\un a}\,\cE^{\tilde\mu}{}_{\un b}$ (23 terms).} $b^{-2}\,\big[D_{\un c}\cE_{\tilde\mu\un a}\,\cE^{\tilde\mu}{}_{\un b}\big]^{(5)}=$\nopagebreak
\begin{flushleft}\scriptsize
$G_{\ov a\un b\ov b\un d}\big[\tfrac{1}{2}F_{\un e}{}^{\ov a\ov b}D_{\un c}F_{\un a}{}^{\un d\un e}-\tfrac{1}{2}D_{\un c}D_{\un a}F^{\un d\ov a\ov b}+D_{\un c}D^{\un d}F_{\un a}{}^{\ov a\ov b}-G_{\un c}{}^{\ov b\ov a}{}_{\un a}{}^{\un d}-G_{\un c}{}^{\ov a}{}_{\un a}{}^{\ov b\un d}+G_{\un c}{}^{\ov b}{}_{\un a}{}^{\ov a\un d}\big]$\allowbreak\ 
$+F_{\un d\ov a\ov b}\big[\tfrac{1}{2}F_{\un b}{}^{\un d}{}_{\un e}G_{\un c}{}^{\ov b}{}_{\un a}{}^{\ov a\un e}-\tfrac{1}{2}D_{\un c}F^{\un d\ov a}{}_{\ov c}G^{\ov b}{}_{\un a}{}^{\ov c}{}_{\un b}+\tfrac{1}{2}D_{\un c}F^{\un d\ov b}{}_{\ov c}G^{\ov a}{}_{\un b}{}^{\ov c}{}_{\un a}\big]$\allowbreak\ 
$+D_{\ov a}F_{\un b\ov b\ov c}\big[\tfrac{1}{2}D_{\un c}D^{\ov a}F_{\un a}{}^{\ov b\ov c}+\tfrac{1}{2}G_{\un c}{}^{\ov c\ov b\ov a}{}_{\un a}+\tfrac{1}{2}G_{\un c}{}^{\ov a}{}_{\un a}{}^{\ov c\ov b}\big]$\allowbreak\ 
$+G_{\ov a\ov b\ov c\un b}\big[-\tfrac{1}{2}D_{\un c}D^{\ov c}F_{\un a}{}^{\ov a\ov b}-\tfrac{1}{2}G_{\un c}{}^{\ov b\ov a\ov c}{}_{\un a}-\tfrac{1}{2}G_{\un c}{}^{\ov c}{}_{\un a}{}^{\ov b\ov a}\big]$\allowbreak\ 
$+G_{\un c\ov a\un d\ov b\un b}\big[\tfrac{1}{2}D_{\un a}F^{\un d\ov a\ov b}-D^{\un d}F_{\un a}{}^{\ov a\ov b}+G^{\ov a}{}_{\un a}{}^{\ov b\un d}\big]$\allowbreak\ 
$+G_{\un c\ov a\un a\ov b\un d}\big[-\tfrac{1}{2}D_{\un b}F^{\un d\ov a\ov b}+D^{\un d}F_{\un b}{}^{\ov a\ov b}\big]$\allowbreak\ 
$+G_{\un b\un d}\big[-\tfrac{1}{4}G_{\un c\un a}{}^{\un d}-\tfrac{1}{8}G_{\un c}{}^{\un d}{}_{\un a}\big]$\allowbreak\ 
$-\tfrac{1}{8}G_{\un a\un d}G_{\un c}{}^{\un d}{}_{\un b}$
\end{flushleft}

In this expression the index $\un c$ appears only on explicit derivatives, and $\big[D_{\ov c}\cE_{\tilde\mu\un a}\,\cE^{\tilde\mu}{}_{\un b}\big]^{(5)}$ is obtained from it by replacing $D_{\un c}$ with $D_{\ov c}$.

\paragraph*{The contraction $g\,f^{\tilde\mu\tilde\nu\tilde\rho}\,\cE_{\tilde\mu\un a}\cE_{\tilde\nu\un b}\cE_{\tilde\rho\un c}$ (48 terms).} $b^{-2}\,\big[g\,f^{\tilde\mu\tilde\nu\tilde\rho}\,\cE_{\tilde\mu\un a}\cE_{\tilde\nu\un b}\cE_{\tilde\rho\un c}\big]^{(5)}=$\nopagebreak
\begin{flushleft}\scriptsize
$G_{\ov a\un a\ov b\un d}\big[F_{\un b}{}^{\ov a}{}_{\ov c}\big(-G^{\ov b}{}_{\un c}{}^{\ov c\un d}+G^{\ov b\un d\ov c}{}_{\un c}\big)+F_{\ov c\un c}{}^{\un d}\big(D^{\ov c}F_{\un b}{}^{\ov a\ov b}-G^{\ov a\ov b\ov c}{}_{\un b}\big)-\tfrac{1}{4}F_{\un c}{}^{\ov a\ov b}G_{\un b}{}^{\un d}+F_{\un c}{}^{\ov a}{}_{\ov c}G^{\ov b}{}_{\un b}{}^{\ov c\un d}+F_{\un c}{}^{\un d}{}_{\un e}G^{\ov a}{}_{\un b}{}^{\ov b\un e}+F^{\un d\ov a}{}_{\ov c}G^{\ov b}{}_{\un b}{}^{\ov c}{}_{\un c}-F_{\ov c\un b}{}^{\un d}D^{\ov c}F_{\un c}{}^{\ov a\ov b}-\tfrac{1}{2}G_{\un c}{}^{\ov b\un d\ov a}{}_{\un b}+G^{\un d\ov b}{}_{\un c}{}^{\ov a}{}_{\un b}\big]$\allowbreak\ 
$+F_{\un d\ov a\ov b}\big[G^{\ov a}{}_{\un c\ov c\un a}\big(\tfrac{1}{2}D_{\un b}F^{\un d\ov b\ov c}-D^{\un d}F_{\un b}{}^{\ov b\ov c}-G^{\ov b\un d\ov c}{}_{\un b}\big)+G^{\ov b}{}_{\un a\ov c\un c}\big(\tfrac{1}{2}D_{\un b}F^{\un d\ov a\ov c}-D^{\un d}F_{\un b}{}^{\ov a\ov c}-G^{\ov a\un d\ov c}{}_{\un b}\big)+G^{\ov b}{}_{\un b\ov c\un a}\big(\tfrac{1}{2}D_{\un c}F^{\un d\ov a\ov c}-D^{\un d}F_{\un c}{}^{\ov a\ov c}\big)+\tfrac{1}{4}G^{\ov a}{}_{\un b}{}^{\ov b}{}_{\un a}G_{\un c}{}^{\un d}\big]$\allowbreak\ 
$+G_{\ov a\ov b\ov c\un a}\big[F^{\ov c}{}_{\un b\un d}G^{\ov a\un d\ov b}{}_{\un c}+F_{\un b}{}^{\ov a}{}_{\ov d}G^{\ov b\ov d\ov c}{}_{\un c}-G^{\ov c\ov a}{}_{\un b}{}^{\ov b}{}_{\un c}-G^{\ov c\ov b}{}_{\un c}{}^{\ov a}{}_{\un b}\big]$\allowbreak\ 
$+G_{\ov a\un b\ov b\un d}\big[F_{\un a}{}^{\un d}{}_{\un e}G^{\ov a}{}_{\un c}{}^{\ov b\un e}+\tfrac{1}{4}F_{\un c}{}^{\ov a\ov b}G_{\un a}{}^{\un d}-\tfrac{1}{2}G_{\un a}{}^{\ov b\un d\ov a}{}_{\un c}+G^{\un d\ov b}{}_{\un a}{}^{\ov a}{}_{\un c}\big]$\allowbreak\ 
$+F_{\ov a\un c\un d}\big[G^{\un d}{}_{\un e}\big(-\tfrac{1}{2}G^{\ov a}{}_{\un a\un b}{}^{\un e}+\tfrac{1}{2}G^{\ov a}{}_{\un b\un a}{}^{\un e}\big)-F_{\un b\ov b\ov c}G^{\ov a\ov c}{}_{\un a}{}^{\ov b\un d}\big]$\allowbreak\ 
$+D_{\ov a}F_{\un b\ov b\ov c}\big[G^{\ov a\ov b}{}_{\un c}{}^{\ov c}{}_{\un a}+G^{\ov a\ov c}{}_{\un a}{}^{\ov b}{}_{\un c}+\tfrac{1}{2}\tilde G^{\ov c\ov b}{}_{\un a}{}^{\ov a}{}_{\un c}\big]$\allowbreak\ 
$+D_{\ov a}F_{\un c\ov b\ov c}\big[G^{\ov a\ov b}{}_{\un a}{}^{\ov c}{}_{\un b}-\tfrac{1}{2}\tilde G^{\ov c\ov b}{}_{\un a}{}^{\ov a}{}_{\un b}+\tfrac{1}{2}\tilde G^{\ov c\ov b}{}_{\un b}{}^{\ov a}{}_{\un a}\big]$\allowbreak\ 
$+G_{\ov a\un c\ov b\un d}\big[\tfrac{1}{2}G_{\un a}{}^{\ov b\un d\ov a}{}_{\un b}-G^{\un d\ov b}{}_{\un a}{}^{\ov a}{}_{\un b}\big]$\allowbreak\ 
$+G_{\ov a\un a\un d}\big[\tfrac{1}{2}G^{\ov a}{}_{\un b\un c}{}^{\un d}-\tfrac{1}{2}G^{\ov a}{}_{\un c\un b}{}^{\un d}\big]$\allowbreak\ 
$+G_{\ov a\un b\un d}\big[-\tfrac{1}{2}G^{\ov a}{}_{\un a\un c}{}^{\un d}+\tfrac{1}{2}G^{\ov a}{}_{\un c\un a}{}^{\un d}\big]$\allowbreak\ 
$+G_{\ov a\un c\un d}\big[\tfrac{1}{2}G^{\ov a}{}_{\un a\un b}{}^{\un d}-\tfrac{1}{2}G^{\ov a}{}_{\un b\un a}{}^{\un d}\big]$\allowbreak\ 
$-F_{\un b\un d\un e}G_{\ov a\un a\ov b\un c}G^{\ov a\un d\ov b\un e}$\allowbreak\ 
$-\tfrac{1}{2}F_{\ov a\un b\un d}G^{\ov a}{}_{\un c\un a\un e}G^{\un d\un e}$\allowbreak\ 
$-G_{\ov a\ov b\ov c\un b}G^{\ov c\ov b}{}_{\un a}{}^{\ov a}{}_{\un c}$
\end{flushleft}

\paragraph*{The square of the field strength (113 terms).} $b^{-2}\,\big[\Xi_{\tilde\mu\un b\un c}\,\Xi^{\tilde\mu\un b\un c}\big]^{(6)}=$\nopagebreak
\begin{flushleft}\scriptsize
$G_{\ov a\un d\ov b\un e}\big[F_{\un f}{}^{\ov b}{}_{\ov c}\big(-2F^{\un d\ov a}{}_{\ov d}G^{\ov c\un f\ov d\un e}-4F^{\un d\un e}{}_{\un g}G^{\ov a\un g\ov c\un f}+8F^{\un e\ov a}{}_{\ov d}G^{\ov c\un f\ov d\un d}+2D^{\un e}D^{\un d}F^{\un f\ov a\ov c}-4D^{\un f}D^{\un d}F^{\un e\ov a\ov c}+2D^{\un f}D^{\un e}F^{\un d\ov a\ov c}+8G^{\un f\ov c\ov a\un e\un d}-8G^{\un d\ov c\un f\ov a\un e}-4G^{\un e\ov a\un d\ov c\un f}+16G^{\un f\ov c\un d\ov a\un e}-8G^{\un f\ov c\un e\ov a\un d}\big)+F_{\ov c}{}^{\un e}{}_{\un f}\big(F_{\un g}{}^{\ov a\ov b}\{-4G^{\ov c\un f\un d\un g}+4G^{\ov c\un g\un d\un f}\}+2F^{\un d\ov b}{}_{\ov d}G^{\ov a\ov d\ov c\un f}-4D^{\un f}D^{\ov c}F^{\un d\ov a\ov b}-4G^{\un f\ov c\un d\ov b\ov a}\big)+D_{\un f}F^{\un d\ov a}{}_{\ov c}\big(12D^{\un e}F^{\un f\ov b\ov c}-4D^{\un f}F^{\un e\ov b\ov c}+12G^{\ov b\un e\ov c\un f}\big)+D^{\ov a}F^{\un d}{}_{\ov c\ov d}\big(D^{\ov b}F^{\un e\ov c\ov d}-2G^{\ov c\ov d\ov b\un e}\big)+D^{\ov a}F^{\un e}{}_{\ov c\ov d}\big(-2D^{\ov b}F^{\un d\ov c\ov d}+4G^{\ov c\ov d\ov b\un d}\big)+D_{\ov c}F_{\un f}{}^{\ov a\ov b}\big(-8G^{\ov c\un e\un d\un f}+4G^{\ov c\un f\un d\un e}\big)-4F^{\un d\un e}{}_{\un f}F_{\un g}{}^{\ov a}{}_{\ov c}G^{\ov b\un g\ov c\un f}-4F^{\un e}{}_{\un f\un g}G^{\un f\ov a\un d\ov b\un g}-6D^{\un d}F_{\un f}{}^{\ov a}{}_{\ov c}D^{\un e}F^{\un f\ov b\ov c}+2D_{\ov c}F^{\un d\ov a}{}_{\ov d}D^{\ov c}F^{\un e\ov b\ov d}+G_{\ov c\ov d}{}^{\ov a\un d}G^{\ov c\ov d\ov b\un e}-2G_{\ov c\ov d}{}^{\ov a\un e}G^{\ov c\ov d\ov b\un d}-2G^{\ov a\un d}{}_{\ov c\un f}G^{\ov b\un e\ov c\un f}+G^{\ov a}{}_{\un f}{}^{\ov b\un d}G^{\un e\un f}-G^{\ov a}{}_{\un f}{}^{\ov b\un e}G^{\un d\un f}-4G^{\ov a}{}_{\un f\ov c}{}^{\un d}G^{\ov b\un f\ov c\un e}\big]$\allowbreak\ 
$+G_{\un d\ov a\un e\ov b\un f}\big[F_{\un g}{}^{\ov a\ov b}\big(2D^{\un d}F^{\un e\un f\un g}-2D^{\un e}F^{\un d\un f\un g}\big)+2F^{\un d\ov a\ov b}G^{\un e\un f}-F^{\un e\ov a\ov b}G^{\un d\un f}-4F_{\ov c}{}^{\un d\un f}D^{\ov c}F^{\un e\ov a\ov b}-2D^{\un d}D^{\un e}F^{\un f\ov a\ov b}+4D^{\un d}D^{\un f}F^{\un e\ov a\ov b}+2D^{\un e}D^{\un d}F^{\un f\ov a\ov b}-4D^{\un e}D^{\un f}F^{\un d\ov a\ov b}+4G^{\un d\ov a\ov b\un e\un f}+4G^{\un e\ov b\ov a\un d\un f}-2G^{\un d\ov a\un e\ov b\un f}+4G^{\un d\ov a\un f\ov b\un e}+2G^{\un d\ov b\un e\ov a\un f}+2G^{\un e\ov a\un d\ov b\un f}-8G^{\un e\ov a\un f\ov b\un d}-2G^{\un e\ov b\un d\ov a\un f}-4G^{\un e\ov b\un f\ov a\un d}+2G^{\un f\ov a\un e\ov b\un d}+4G^{\un f\ov b\un e\ov a\un d}\big]$\allowbreak\ 
$+F_{\un d\ov a\ov b}\big[G_{\ov c\un e}{}^{\un d}{}_{\un f}\big(-2D^{\un e}D^{\ov c}F^{\un f\ov a\ov b}+2D^{\un f}D^{\ov c}F^{\un e\ov a\ov b}-2\tilde G^{\ov b\ov a\un f\ov c\un e}+2G^{\un f\ov b\ov a\ov c\un e}-2G^{\un e\ov c\un f\ov b\ov a}+2G^{\un f\ov c\un e\ov b\ov a}\big)+G^{\ov a}{}_{\ov c\ov d\un e}\big(2F^{\un d\ov b}{}_{\ov e}G^{\ov c\ov e\ov d\un e}-4D^{\un d}D^{\ov d}F^{\un e\ov b\ov c}-4\tilde G^{\ov b\ov c\un d\ov d\un e}+4G^{\un d\ov b\ov c\ov d\un e}+4G^{\un d\ov d\un e\ov b\ov c}\big)+G^{\ov b}{}_{\ov c\ov d\un e}\big(-4G^{\ov d\ov a\un e\ov c\un d}+4G^{\ov d\ov c\un e\ov a\un d}\big)\big]$\allowbreak\ 
$+G_{\ov a\ov b\un d\ov c\un e}\big[4D^{\un d}D^{\ov a}F^{\un e\ov b\ov c}-4D^{\un e}D^{\ov a}F^{\un d\ov b\ov c}+2G^{\ov a\ov b\un d\ov c\un e}-4G^{\ov a\ov b\un e\ov c\un d}-2G^{\ov a\ov c\un d\ov b\un e}+2G^{\ov a\ov c\un e\ov b\un d}-4\tilde G^{\ov c\ov b\un d\ov a\un e}+4\tilde G^{\ov c\ov b\un e\ov a\un d}-4G^{\un e\ov c\ov b\ov a\un d}-4G^{\un d\ov a\un e\ov b\ov c}-4G^{\un e\ov a\un d\ov c\ov b}\big]$\allowbreak\ 
$+D_{\un d}F_{\un e\ov a\ov b}\big[D^{\ov a}F^{\un e}{}_{\ov c\ov d}\big(-2D^{\ov b}F^{\un d\ov c\ov d}+2G^{\ov c\ov d\ov b\un d}\big)+2F^{\ov a\un e}{}_{\un f}G^{\ov b\un d\un f}-\tfrac{1}{2}D^{\un d}F_{\un f}{}^{\ov a\ov b}G^{\un e\un f}+8D^{\un d}F_{\un f}{}^{\ov a}{}_{\ov c}D^{\un f}F^{\un e\ov b\ov c}+\tfrac{1}{2}D^{\un e}F_{\un f}{}^{\ov a\ov b}G^{\un d\un f}-4D^{\un e}F_{\un f}{}^{\ov a}{}_{\ov c}D^{\un f}F^{\un d\ov b\ov c}+4D_{\ov c}F^{\un d\ov a}{}_{\ov d}D^{\ov c}F^{\un e\ov b\ov d}+2D_{\ov c}F_{\un f}{}^{\ov a\ov b}G^{\ov c\un d\un e\un f}-2G_{\ov c\ov d}{}^{\ov a\un e}G^{\ov c\ov d\ov b\un d}\big]$\allowbreak\ 
$+D_{\un d}D_{\ov a}F_{\un e\ov b\ov c}\big[D^{\un d}D^{\ov a}F^{\un e\ov b\ov c}-D^{\un e}D^{\ov a}F^{\un d\ov b\ov c}-2\tilde G^{\ov c\ov b\un d\ov a\un e}+2\tilde G^{\ov c\ov b\un e\ov a\un d}+2G^{\un d\ov c\ov b\ov a\un e}-2G^{\un e\ov c\ov b\ov a\un d}+2G^{\un d\ov a\un e\ov c\ov b}-2G^{\un e\ov a\un d\ov c\ov b}\big]$\allowbreak\ 
$+G_{\un d\ov a\un e\ov b\ov c}\big[2\tilde G^{\ov c\ov b\un d\ov a\un e}-2\tilde G^{\ov c\ov b\un e\ov a\un d}-2G^{\un d\ov c\ov b\ov a\un e}+2G^{\un e\ov c\ov b\ov a\un d}-G^{\un d\ov a\un e\ov c\ov b}+G^{\un e\ov a\un d\ov c\ov b}\big]$\allowbreak\ 
$+G_{\un d\un e\un f}\big[2F_{\ov a}{}^{\un f}{}_{\un g}G^{\ov a\un d\un e\un g}-\tfrac{1}{2}G^{\un d\un e\un f}-\tfrac{1}{2}G^{\un d\un f\un e}+\tfrac{1}{2}G^{\un e\un d\un f}+\tfrac{1}{2}G^{\un e\un f\un d}\big]$\allowbreak\ 
$+G_{\un d\ov a\ov b\ov c\un e}\big[2\tilde G^{\ov b\ov a\un d\ov c\un e}-G^{\un d\ov b\ov a\ov c\un e}+G^{\un e\ov b\ov a\ov c\un d}\big]$\allowbreak\ 
$-\tilde G_{\ov a\ov b\un d\ov c\un e}\tilde G^{\ov b\ov a\un d\ov c\un e}$\allowbreak\ 
$-G_{\ov a\un d\un e\un f}G^{\ov a\un d\un f}{}_{\un g}G^{\un e\un g}$
\end{flushleft}

\paragraph*{The contraction $D_{\un a}\cE_{\tilde\mu\un c}\,\Xi^{\tilde\mu}{}_{\un b}{}^{\un c}$ (100 terms).} $b^{-2}\,\big[D_{\un a}\cE_{\tilde\mu\un c}\,\Xi^{\tilde\mu}{}_{\un b}{}^{\un c}\big]^{(6)}=$\nopagebreak
\begin{flushleft}\scriptsize
$G_{\un a\ov a\un d\ov b\un e}\big[F_{\un b}{}^{\ov a}{}_{\ov c}\big(-2G^{\ov b\un d\ov c\un e}+G^{\ov b\un e\ov c\un d}\big)+F_{\un f}{}^{\ov a\ov b}\big(\tfrac{1}{2}D_{\un b}F^{\un d\un e\un f}-\tfrac{1}{2}D^{\un d}F_{\un b}{}^{\un e\un f}\big)-F_{\un b}{}^{\un e}{}_{\un f}G^{\ov a\un d\ov b\un f}-\tfrac{1}{4}F^{\un d\ov a\ov b}G_{\un b}{}^{\un e}+F^{\un d\ov a}{}_{\ov c}G^{\ov b}{}_{\un b}{}^{\ov c\un e}+\tfrac{1}{2}F^{\un e\ov b}{}_{\ov c}G^{\ov a\un d\ov c}{}_{\un b}-F_{\ov c\un b}{}^{\un e}D^{\ov c}F^{\un d\ov a\ov b}-\tfrac{1}{2}D_{\un b}D^{\un d}F^{\un e\ov a\ov b}+D_{\un b}D^{\un e}F^{\un d\ov a\ov b}+\tfrac{1}{2}D^{\un d}D_{\un b}F^{\un e\ov a\ov b}-D^{\un d}D^{\un e}F_{\un b}{}^{\ov a\ov b}+G^{\un d\ov b\ov a}{}_{\un b}{}^{\un e}-G_{\un b}{}^{\ov a\un d\ov b\un e}+2G_{\un b}{}^{\ov a\un e\ov b\un d}+G_{\un b}{}^{\ov b\un d\ov a\un e}-\tfrac{1}{2}G_{\un b}{}^{\ov b\un e\ov a\un d}+G^{\un d\ov a}{}_{\un b}{}^{\ov b\un e}-2G^{\un d\ov a\un e\ov b}{}_{\un b}-G^{\un d\ov b}{}_{\un b}{}^{\ov a\un e}+\tfrac{1}{2}G^{\un e\ov a\un d\ov b}{}_{\un b}-\tfrac{1}{2}G^{\un e\ov b}{}_{\un b}{}^{\ov a\un d}+G^{\un e\ov b\un d\ov a}{}_{\un b}\big]$\allowbreak\ 
$+D_{\un a}F_{\un d\ov a\ov b}\big[D^{\ov a}F^{\un d}{}_{\ov c\ov d}\big(-\tfrac{1}{2}D^{\ov b}F_{\un b}{}^{\ov c\ov d}+\tfrac{1}{2}G^{\ov c\ov d\ov b}{}_{\un b}\big)+D_{\un b}F_{\un e}{}^{\ov a}{}_{\ov c}\big(-2D^{\un d}F^{\un e\ov b\ov c}+\tfrac{3}{2}D^{\un e}F^{\un d\ov b\ov c}\big)+D_{\un e}F_{\un b}{}^{\ov a}{}_{\ov c}\big(\tfrac{3}{2}G^{\ov b\un d\ov c\un e}-G^{\ov b\un e\ov c\un d}\big)+D_{\un e}F_{\un b}{}^{\ov b}{}_{\ov c}\big(-2D^{\un d}F^{\un e\ov a\ov c}+\tfrac{1}{2}D^{\un e}F^{\un d\ov a\ov c}\big)+G^{\un d}{}_{\un e}\big(-\tfrac{1}{4}D_{\un b}F^{\un e\ov a\ov b}+\tfrac{1}{8}D^{\un e}F_{\un b}{}^{\ov a\ov b}\big)+\tfrac{1}{2}F^{\ov a\un d}{}_{\un e}G^{\ov b}{}_{\un b}{}^{\un e}+\tfrac{3}{2}D_{\un b}F_{\un e}{}^{\ov b}{}_{\ov c}G^{\ov a\un d\ov c\un e}+\tfrac{1}{8}D^{\un d}F_{\un e}{}^{\ov a\ov b}G_{\un b}{}^{\un e}+D_{\ov c}F_{\un b}{}^{\ov a}{}_{\ov d}D^{\ov c}F^{\un d\ov b\ov d}+\tfrac{1}{2}D_{\ov c}F_{\un e}{}^{\ov a\ov b}G^{\ov c}{}_{\un b}{}^{\un d\un e}-\tfrac{1}{2}G_{\ov c\ov d}{}^{\ov a\un d}G^{\ov c\ov d\ov b}{}_{\un b}\big]$\allowbreak\ 
$+D_{\un a}D_{\ov a}F_{\un d\ov b\ov c}\big[F_{\un e}{}^{\ov b\ov c}\big(\tfrac{1}{2}G^{\ov a}{}_{\un b}{}^{\un d\un e}-\tfrac{1}{2}G^{\ov a\un d}{}_{\un b}{}^{\un e}\big)-F^{\ov a}{}_{\un b\un e}G^{\ov b\un e\ov c\un d}-F_{\un b}{}^{\ov b}{}_{\ov d}G^{\ov c\ov d\ov a\un d}+\tfrac{1}{2}D_{\un b}D^{\ov a}F^{\un d\ov b\ov c}-\tfrac{1}{2}D^{\un d}D^{\ov a}F_{\un b}{}^{\ov b\ov c}+G^{\ov a\ov b}{}_{\un b}{}^{\ov c\un d}+G^{\ov a\ov c\un d\ov b}{}_{\un b}-\tfrac{1}{2}\tilde G^{\ov c\ov b}{}_{\un b}{}^{\ov a\un d}+\tfrac{1}{2}\tilde G^{\ov c\ov b\un d\ov a}{}_{\un b}+\tfrac{1}{2}G_{\un b}{}^{\ov c\ov b\ov a\un d}-\tfrac{1}{2}G^{\un d\ov c\ov b\ov a}{}_{\un b}+\tfrac{1}{2}G_{\un b}{}^{\ov a\un d\ov c\ov b}-\tfrac{1}{2}G^{\un d\ov a}{}_{\un b}{}^{\ov c\ov b}\big]$\allowbreak\ 
$+G_{\un a\ov a\un d\ov b\ov c}\big[F_{\un e}{}^{\ov b\ov c}\big(-\tfrac{1}{2}G^{\ov a}{}_{\un b}{}^{\un d\un e}+\tfrac{1}{2}G^{\ov a\un d}{}_{\un b}{}^{\un e}\big)+F^{\ov a}{}_{\un b\un e}G^{\ov b\un e\ov c\un d}+F_{\un b}{}^{\ov b}{}_{\ov d}G^{\ov c\ov d\ov a\un d}-\tfrac{1}{2}D_{\un b}D^{\ov a}F^{\un d\ov b\ov c}+\tfrac{1}{2}D^{\un d}D^{\ov a}F_{\un b}{}^{\ov b\ov c}-G^{\ov a\ov b}{}_{\un b}{}^{\ov c\un d}-G^{\ov a\ov c\un d\ov b}{}_{\un b}+\tfrac{1}{2}\tilde G^{\ov c\ov b}{}_{\un b}{}^{\ov a\un d}-\tfrac{1}{2}\tilde G^{\ov c\ov b\un d\ov a}{}_{\un b}-\tfrac{1}{2}G_{\un b}{}^{\ov c\ov b\ov a\un d}+\tfrac{1}{2}G^{\un d\ov c\ov b\ov a}{}_{\un b}-\tfrac{1}{2}G_{\un b}{}^{\ov a\un d\ov c\ov b}+\tfrac{1}{2}G^{\un d\ov a}{}_{\un b}{}^{\ov c\ov b}\big]$\allowbreak\ 
$+G_{\un a\ov a\ov b\ov c\un d}\big[F_{\un b}{}^{\ov a}{}_{\ov d}G^{\ov b\ov d\ov c\un d}+\tfrac{1}{2}F_{\un e}{}^{\ov a\ov b}G^{\ov c\un d}{}_{\un b}{}^{\un e}-\tfrac{1}{2}D_{\un b}D^{\ov c}F^{\un d\ov a\ov b}+\tfrac{1}{2}D^{\un d}D^{\ov c}F_{\un b}{}^{\ov a\ov b}-G^{\ov c\ov b\un d\ov a}{}_{\un b}+\tfrac{1}{2}\tilde G^{\ov b\ov a}{}_{\un b}{}^{\ov c\un d}-\tfrac{1}{2}G_{\un b}{}^{\ov b\ov a\ov c\un d}+\tfrac{1}{2}G^{\un d\ov b\ov a\ov c}{}_{\un b}-\tfrac{1}{2}G_{\un b}{}^{\ov c\un d\ov b\ov a}+\tfrac{1}{2}G^{\un d\ov c}{}_{\un b}{}^{\ov b\ov a}\big]$\allowbreak\ 
$+D_{\un a}D_{\un d}F_{\un e\ov a\ov b}\big[F_{\un b}{}^{\ov a}{}_{\ov c}\big(-G^{\ov b\un d\ov c\un e}+\tfrac{1}{2}G^{\ov b\un e\ov c\un d}\big)-\tfrac{1}{2}F^{\un e\ov b}{}_{\ov c}G^{\ov a\un d\ov c}{}_{\un b}-\tfrac{1}{2}G_{\un b}{}^{\ov a\un d\ov b\un e}+G_{\un b}{}^{\ov a\un e\ov b\un d}+\tfrac{1}{2}G^{\un d\ov a}{}_{\un b}{}^{\ov b\un e}-G^{\un e\ov a}{}_{\un b}{}^{\ov b\un d}\big]$\allowbreak\ 
$+G_{\un a\un d\un e}\big[\tfrac{1}{2}F_{\ov a}{}^{\un e}{}_{\un f}G^{\ov a}{}_{\un b}{}^{\un d\un f}-\tfrac{1}{4}G_{\un b}{}^{\un d\un e}-\tfrac{1}{4}G_{\un b}{}^{\un e\un d}+\tfrac{1}{4}G^{\un d}{}_{\un b}{}^{\un e}+\tfrac{1}{8}G^{\un d\un e}{}_{\un b}+\tfrac{1}{8}G^{\un e}{}_{\un b}{}^{\un d}\big]$\allowbreak\ 
$+F_{\un d\ov a\ov b}\big[G_{\un a\ov c\un e}{}^{\ov b}{}_{\un b}\big(-\tfrac{3}{2}D^{\un d}F^{\un e\ov a\ov c}+2D^{\un e}F^{\un d\ov a\ov c}-\tfrac{3}{2}G^{\ov a\un d\ov c\un e}\big)+\tfrac{1}{2}G_{\un a}{}^{\ov b}{}_{\un e}{}^{\ov a}{}_{\un b}G^{\un d\un e}\big]$\allowbreak\ 
$+G_{\ov a\un d\ov b\un e}\big[D_{\un a}F^{\un d\un e}{}_{\un f}\big(\tfrac{1}{2}D_{\un b}F^{\un f\ov a\ov b}-\tfrac{1}{2}D^{\un f}F_{\un b}{}^{\ov a\ov b}\big)+2F_{\un b}{}^{\ov b}{}_{\ov c}G_{\un a}{}^{\ov c\ov a\un e\un d}\big]$\allowbreak\ 
$+G_{\un a\ov a\ov b\un d\un e}\big[2G_{\un b}{}^{\ov a\un d\ov b\un e}+G^{\un d\ov b}{}_{\un b}{}^{\ov a\un e}\big]$
\end{flushleft}

At order $b^{3}$ one more step of \eqref{dsrule} gives $\chi^{(6)}_{\un a\un b}$ with $440$ terms, $\big[D_{\un c}\cE_{\tilde\mu\un a}\,\cE^{\tilde\mu}{}_{\un b}\big]^{(7)}$ and $\big[D_{\ov c}\cE_{\tilde\mu\un a}\,\cE^{\tilde\mu}{}_{\un b}\big]^{(7)}$ with $1168$ terms each, $\big[g\,f^{\tilde\mu\tilde\nu\tilde\rho}\,\cE_{\tilde\mu\un a}\cE_{\tilde\nu\un b}\cE_{\tilde\rho\un c}\big]^{(7)}$ with $2907$ terms and $\big[\Xi_{\tilde\mu\un b\un c}\,\Xi^{\tilde\mu\un b\un c}\big]^{(8)}$ with $5033$ terms. These are the only cubic-order data that enter the fluxes $F^{(7)}$ and $\cR^{(3,0)}$, and they are given in appendix \ref{app:blocks3}.

\section{The gauge-invariant contractions at cubic order}
\label{app:blocks3}

This appendix contains the terms of order $b^{3}$ of the gauge-invariant contractions of section \ref{sec:fluxexp}, in the notation and with the conventions of appendix \ref{app:blocks}. Together with \eqref{chiexp3}--\eqref{PiPi}, with \eqref{blocks1} and with the second-order terms of appendix \ref{app:blocks}, they determine the extended frame and the fluxes $F^{(7)}$ of \eqref{fluxnum}, and hence $\cR^{(3,0)}$ through \eqref{Rnum}, up to total derivatives and the identities \eqref{idsdouble} and \eqref{dilidsdouble}. Each expression is given without its power of $b$, and the terms are grouped by the number of fluxes and of derivatives. The expressions have not been reduced with the Bianchi identities or with the commutator of two flat derivatives, so the lists are not minimal.

\paragraph*{The matrix $\chi_{\un a\un b}$ (440 terms).} $-b^{-3}\,\chi^{(6)}_{\un a\un b}$ is the sum of the following terms.

\medskip\noindent\textit{Terms with 2 fluxes and 4 derivatives (1 term).}\nopagebreak
\begin{flushleft}\scriptsize
$\tfrac{1}{2}D_{\ov a}D_{\ov b}F_{\un a\ov c\ov d}D^{\ov a}D^{\ov b}F_{\un b}{}^{\ov c\ov d}$
\end{flushleft}

\medskip\noindent\textit{Terms with 3 fluxes and 3 derivatives (34 terms).}\nopagebreak
\begin{flushleft}\scriptsize
$D_{\ov a}F_{\un d\ov b\ov c}\big[D^{\ov a}F_{\un a}{}^{\ov c}{}_{\ov d}\big(-D_{\un b}F^{\un d\ov b\ov d}+2D^{\un d}F_{\un b}{}^{\ov b\ov d}\big)+D^{\ov a}F_{\un b}{}^{\ov c}{}_{\ov d}\big(-D_{\un a}F^{\un d\ov b\ov d}+2D^{\un d}F_{\un a}{}^{\ov b\ov d}\big)+D_{\ov d}F_{\un a}{}^{\ov b\ov c}\big(\tfrac{1}{4}D_{\un b}F^{\un d\ov a\ov d}-\tfrac{1}{2}D^{\un d}F_{\un b}{}^{\ov a\ov d}\big)+D_{\ov d}F_{\un b}{}^{\ov b\ov c}\big(\tfrac{1}{4}D_{\un a}F^{\un d\ov a\ov d}-\tfrac{1}{2}D^{\un d}F_{\un a}{}^{\ov a\ov d}\big)\big]$\allowbreak\ 
$+D_{\un a}D_{\ov a}F_{\un d\ov b\ov c}\big[\tfrac{1}{2}G^{\ov a\ov b\un d\ov c}{}_{\un b}+\tfrac{1}{2}G^{\ov a\ov c}{}_{\un b}{}^{\ov b\un d}+\tfrac{1}{4}\tilde G^{\ov c\ov b}{}_{\un b}{}^{\ov a\un d}-\tfrac{1}{4}\tilde G^{\ov c\ov b\un d\ov a}{}_{\un b}\big]$\allowbreak\ 
$+D_{\un b}D_{\ov a}F_{\un d\ov b\ov c}\big[\tfrac{1}{2}G^{\ov a\ov b\un d\ov c}{}_{\un a}+\tfrac{1}{2}G^{\ov a\ov c}{}_{\un a}{}^{\ov b\un d}+\tfrac{1}{4}\tilde G^{\ov c\ov b}{}_{\un a}{}^{\ov a\un d}-\tfrac{1}{4}\tilde G^{\ov c\ov b\un d\ov a}{}_{\un a}\big]$\allowbreak\ 
$+D_{\un d}D_{\ov a}F_{\un a\ov b\ov c}\big[-G^{\ov a\ov b\un d\ov c}{}_{\un b}-G^{\ov a\ov c}{}_{\un b}{}^{\ov b\un d}-\tfrac{1}{2}\tilde G^{\ov c\ov b}{}_{\un b}{}^{\ov a\un d}+\tfrac{1}{2}\tilde G^{\ov c\ov b\un d\ov a}{}_{\un b}\big]$\allowbreak\ 
$+D_{\un d}D_{\ov a}F_{\un b\ov b\ov c}\big[-G^{\ov a\ov b\un d\ov c}{}_{\un a}-G^{\ov a\ov c}{}_{\un a}{}^{\ov b\un d}-\tfrac{1}{2}\tilde G^{\ov c\ov b}{}_{\un a}{}^{\ov a\un d}+\tfrac{1}{2}\tilde G^{\ov c\ov b\un d\ov a}{}_{\un a}\big]$\allowbreak\ 
$+D_{\ov a}D_{\ov b}F_{\un a\ov c\ov d}\big[-\tfrac{1}{2}F_{\un d}{}^{\ov c\ov d}D^{\ov a}F^{\ov b}{}_{\un b}{}^{\un d}+\tfrac{1}{2}G^{\ov a\ov d\ov c\ov b}{}_{\un b}+\tfrac{1}{2}G^{\ov b\ov d\ov c\ov a}{}_{\un b}\big]$\allowbreak\ 
$+D_{\ov a}D_{\ov b}F_{\un b\ov c\ov d}\big[-\tfrac{1}{2}F_{\un d}{}^{\ov c\ov d}D^{\ov a}F^{\ov b}{}_{\un a}{}^{\un d}+\tfrac{1}{2}G^{\ov a\ov d\ov c\ov b}{}_{\un a}+\tfrac{1}{2}G^{\ov b\ov d\ov c\ov a}{}_{\un a}\big]$\allowbreak\ 
$+G_{\ov a\ov b\un a\ov c\un d}\big[-\tfrac{1}{2}D^{\ov a}D_{\un b}F^{\un d\ov b\ov c}+D^{\ov a}D^{\un d}F_{\un b}{}^{\ov b\ov c}\big]$\allowbreak\ 
$+G_{\ov a\ov b\un b\ov c\un d}\big[-\tfrac{1}{2}D^{\ov a}D_{\un a}F^{\un d\ov b\ov c}+D^{\ov a}D^{\un d}F_{\un a}{}^{\ov b\ov c}\big]$
\end{flushleft}

\medskip\noindent\textit{Terms with 4 fluxes and 2 derivatives (163 terms).}\nopagebreak
\begin{flushleft}\scriptsize
$F_{\un d\ov a\ov b}\big[G^{\ov a}{}_{\un e\ov c\un a}\big(-\tfrac{1}{2}D_{\un b}D^{\un d}F^{\un e\ov b\ov c}+\tfrac{1}{4}D_{\un b}D^{\un e}F^{\un d\ov b\ov c}-\tfrac{1}{2}D^{\un e}D_{\un b}F^{\un d\ov b\ov c}+D^{\un e}D^{\un d}F_{\un b}{}^{\ov b\ov c}\big)+G^{\ov b}{}_{\un a\ov c\un e}\big(-\tfrac{1}{4}D_{\un b}D^{\un d}F^{\un e\ov a\ov c}-\tfrac{1}{2}D^{\un e}D_{\un b}F^{\un d\ov a\ov c}+D^{\un e}D^{\un d}F_{\un b}{}^{\ov a\ov c}\big)+G^{\ov b}{}_{\un b\ov c\un e}\big(-\tfrac{1}{4}D_{\un a}D^{\un d}F^{\un e\ov a\ov c}-\tfrac{1}{2}D^{\un e}D_{\un a}F^{\un d\ov a\ov c}+D^{\un e}D^{\un d}F_{\un a}{}^{\ov a\ov c}\big)+D_{\ov c}F^{\un d\ov a}{}_{\ov d}\big(-\tfrac{3}{2}G^{\ov c\ov d}{}_{\un a}{}^{\ov b}{}_{\un b}-\tilde G^{\ov b\ov d}{}_{\un a}{}^{\ov c}{}_{\un b}\big)+D_{\ov c}F_{\ov d\un a}{}^{\un d}\big(-\tfrac{1}{2}G^{\ov c\ov b\ov a\ov d}{}_{\un b}-\tfrac{1}{2}G^{\ov d\ov b\ov a\ov c}{}_{\un b}\big)+D_{\ov c}F_{\ov d\un b}{}^{\un d}\big(-\tfrac{1}{2}G^{\ov c\ov b\ov a\ov d}{}_{\un a}-\tfrac{1}{2}G^{\ov d\ov b\ov a\ov c}{}_{\un a}\big)+D_{\un a}D_{\ov c}F_{\un e}{}^{\ov a\ov b}\big(\tfrac{1}{4}G^{\ov c}{}_{\un b}{}^{\un d\un e}+\tfrac{1}{4}G^{\ov c\un e}{}_{\un b}{}^{\un d}\big)+D_{\un b}D_{\ov c}F_{\un e}{}^{\ov a\ov b}\big(\tfrac{1}{4}G^{\ov c}{}_{\un a}{}^{\un d\un e}+\tfrac{1}{4}G^{\ov c\un e}{}_{\un a}{}^{\un d}\big)+D_{\un e}D_{\ov c}F_{\un a}{}^{\ov a\ov b}\big(-\tfrac{1}{2}G^{\ov c}{}_{\un b}{}^{\un d\un e}-\tfrac{1}{2}G^{\ov c\un e}{}_{\un b}{}^{\un d}\big)+D_{\un e}D_{\ov c}F_{\un b}{}^{\ov a\ov b}\big(-\tfrac{1}{2}G^{\ov c}{}_{\un a}{}^{\un d\un e}-\tfrac{1}{2}G^{\ov c\un e}{}_{\un a}{}^{\un d}\big)+G^{\ov a}{}_{\ov c\ov d\un a}\big(-\tfrac{1}{2}D_{\un b}D^{\ov d}F^{\un d\ov b\ov c}+D^{\un d}D^{\ov d}F_{\un b}{}^{\ov b\ov c}\big)+G^{\ov b}{}_{\ov c\ov d\un a}\big(\tfrac{1}{2}D^{\ov d}D_{\un b}F^{\un d\ov a\ov c}%
-D^{\ov d}D^{\un d}F_{\un b}{}^{\ov a\ov c}\big)+\tfrac{1}{2}D_{\ov c}F_{\un b}{}^{\un d}{}_{\un e}G^{\ov c\ov b}{}_{\un a}{}^{\ov a\un e}+\tfrac{3}{2}D_{\ov c}F^{\un d\ov b}{}_{\ov d}G^{\ov c\ov a}{}_{\un b}{}^{\ov d}{}_{\un a}\big]$\allowbreak\ 
$+D_{\ov a}F_{\un d\ov b\ov c}\big[F_{\un b}{}^{\un d}{}_{\un e}\big(\tfrac{1}{2}G^{\ov a\ov b\un e\ov c}{}_{\un a}+2G^{\ov a\ov c}{}_{\un a}{}^{\ov b\un e}+\tfrac{1}{2}\tilde G^{\ov c\ov b}{}_{\un a}{}^{\ov a\un e}-\tfrac{1}{4}\tilde G^{\ov c\ov b\un e\ov a}{}_{\un a}\big)+F_{\un a}{}^{\un d}{}_{\un e}\big(\tfrac{1}{2}G^{\ov a\ov b\un e\ov c}{}_{\un b}+\tfrac{1}{2}\tilde G^{\ov c\ov b}{}_{\un b}{}^{\ov a\un e}-\tfrac{1}{4}\tilde G^{\ov c\ov b\un e\ov a}{}_{\un b}\big)+D^{\ov a}F_{\un b}{}^{\ov b}{}_{\ov d}\big(3G^{\ov c}{}_{\un a}{}^{\ov d\un d}-\tfrac{3}{2}G^{\ov c\un d\ov d}{}_{\un a}\big)+D^{\un d}F_{\un e}{}^{\ov b\ov c}\big(-\tfrac{1}{2}G^{\ov a}{}_{\un a\un b}{}^{\un e}-\tfrac{1}{2}G^{\ov a}{}_{\un b\un a}{}^{\un e}\big)+D_{\ov d}F_{\un a}{}^{\ov b\ov c}\big(G^{\ov a}{}_{\un b}{}^{\ov d\un d}-\tfrac{1}{2}G^{\ov a\un d\ov d}{}_{\un b}\big)+D_{\ov d}F_{\un b}{}^{\ov b\ov c}\big(G^{\ov a}{}_{\un a}{}^{\ov d\un d}-\tfrac{1}{2}G^{\ov a\un d\ov d}{}_{\un a}\big)+G^{\ov b\ov c}{}_{\ov d\un a}\big(-\tfrac{1}{4}D_{\un b}F^{\un d\ov a\ov d}+\tfrac{1}{2}D^{\un d}F_{\un b}{}^{\ov a\ov d}\big)+G^{\ov c}{}_{\ov d}{}^{\ov a}{}_{\un a}\big(D_{\un b}F^{\un d\ov b\ov d}-2D^{\un d}F_{\un b}{}^{\ov b\ov d}\big)-\tfrac{1}{4}D^{\ov a}F_{\un a}{}^{\ov b\ov c}G_{\un b}{}^{\un d}-\tfrac{1}{4}D^{\ov a}F_{\un b}{}^{\ov b\ov c}G_{\un a}{}^{\un d}+D^{\ov a}F^{\un d\ov c}{}_{\ov d}G^{\ov b}{}_{\un b}{}^{\ov d}{}_{\un a}+\tfrac{1}{4}D_{\un a}F_{\un e}{}^{\ov b\ov c}G^{\ov a}{}_{\un b}{}^{\un d\un e}+\tfrac{1}{4}D_{\un b}F_{\un e}{}^{\ov b\ov c}G^{\ov a}{}_{\un a}{}^{\un d\un e}-\tfrac{1}{2}D_{\ov d}F^{\un d\ov b\ov c}G^{\ov a}{}_{\un a}{}^{\ov d}{}_{\un b}\big]$\allowbreak\ 
$+D_{\un d}F_{\un e\ov a\ov b}\big[G^{\ov a\un d}{}_{\ov c\un a}\big(-\tfrac{5}{4}D_{\un b}F^{\un e\ov b\ov c}+2D^{\un e}F_{\un b}{}^{\ov b\ov c}\big)+G^{\ov a\un d}{}_{\ov c\un b}\big(-\tfrac{5}{4}D_{\un a}F^{\un e\ov b\ov c}+2D^{\un e}F_{\un a}{}^{\ov b\ov c}\big)+G^{\ov a\un e}{}_{\ov c\un a}\big(\tfrac{3}{4}D_{\un b}F^{\un d\ov b\ov c}-\tfrac{1}{2}D^{\un d}F_{\un b}{}^{\ov b\ov c}\big)+G^{\ov a\un e}{}_{\ov c\un b}\big(\tfrac{3}{4}D_{\un a}F^{\un d\ov b\ov c}-\tfrac{1}{2}D^{\un d}F_{\un a}{}^{\ov b\ov c}\big)+G^{\ov b}{}_{\un a\ov c}{}^{\un d}\big(-\tfrac{3}{4}D_{\un b}F^{\un e\ov a\ov c}+D^{\un e}F_{\un b}{}^{\ov a\ov c}\big)+G^{\ov b}{}_{\un b\ov c}{}^{\un d}\big(-\tfrac{3}{4}D_{\un a}F^{\un e\ov a\ov c}+D^{\un e}F_{\un a}{}^{\ov a\ov c}\big)+\tfrac{1}{2}F_{\ov c\un a}{}^{\un d}G^{\ov c\ov a}{}_{\un b}{}^{\ov b\un e}+\tfrac{1}{2}F_{\ov c\un b}{}^{\un d}G^{\ov c\ov a}{}_{\un a}{}^{\ov b\un e}+\tfrac{1}{2}D_{\un a}F^{\un d\ov a}{}_{\ov c}G^{\ov b}{}_{\un b}{}^{\ov c\un e}+\tfrac{1}{2}D_{\un b}F^{\un d\ov a}{}_{\ov c}G^{\ov b}{}_{\un a}{}^{\ov c\un e}+\tfrac{1}{2}D_{\ov c}F_{\un a}{}^{\ov a\ov b}G^{\ov c\un d}{}_{\un b}{}^{\un e}+\tfrac{1}{2}D_{\ov c}F_{\un b}{}^{\ov a\ov b}G^{\ov c\un d}{}_{\un a}{}^{\un e}\big]$\allowbreak\ 
$+G_{\ov a\un d\ov b\un e}\big[F_{\un b}{}^{\ov a}{}_{\ov c}\big(-\tfrac{1}{4}D_{\un a}D^{\un d}F^{\un e\ov b\ov c}+\tfrac{1}{2}D_{\un a}D^{\un e}F^{\un d\ov b\ov c}+\tfrac{1}{2}D^{\un d}D_{\un a}F^{\un e\ov b\ov c}-D^{\un d}D^{\un e}F_{\un a}{}^{\ov b\ov c}\big)+F_{\ov c\un b}{}^{\un e}\big(-\tfrac{1}{2}D^{\ov c}D_{\un a}F^{\un d\ov a\ov b}+D^{\ov c}D^{\un d}F_{\un a}{}^{\ov a\ov b}-\tfrac{1}{2}D_{\un a}D^{\ov c}F^{\un d\ov a\ov b}+D^{\un d}D^{\ov c}F_{\un a}{}^{\ov a\ov b}\big)+D_{\un a}F^{\un d\ov a}{}_{\ov c}\big(\tfrac{1}{2}D_{\un b}F^{\un e\ov b\ov c}-D^{\un e}F_{\un b}{}^{\ov b\ov c}\big)+D^{\un d}F_{\un a}{}^{\ov a}{}_{\ov c}\big(-D_{\un b}F^{\un e\ov b\ov c}+2D^{\un e}F_{\un b}{}^{\ov b\ov c}\big)+\tfrac{1}{2}D_{\ov c}F_{\un a}{}^{\un d\un e}D^{\ov c}F_{\un b}{}^{\ov a\ov b}\big]$\allowbreak\ 
$+G_{\ov a\ov b\un d\ov c\un b}\big[3G^{\ov a\ov b}{}_{\un a}{}^{\ov c\un d}-\tfrac{3}{2}G^{\ov a\ov c}{}_{\un a}{}^{\ov b\un d}+G^{\ov a\ov c\un d\ov b}{}_{\un a}+\tilde G^{\ov b\ov c}{}_{\un a}{}^{\ov a\un d}+\tilde G^{\ov c\ov b\un d\ov a}{}_{\un a}-\tfrac{1}{2}G_{\un a}{}^{\ov b\ov c\ov a\un d}+G^{\un d\ov b\ov c\ov a}{}_{\un a}-\tfrac{1}{2}G_{\un a}{}^{\ov a\un d\ov b\ov c}+G^{\un d\ov a}{}_{\un a}{}^{\ov b\ov c}\big]$\allowbreak\ 
$+G_{\ov a\ov b\ov c\un d}\big[F_{\un b}{}^{\ov a}{}_{\ov d}\big(-\tfrac{1}{2}D_{\un a}D^{\ov c}F^{\un d\ov b\ov d}+D^{\un d}D^{\ov c}F_{\un a}{}^{\ov b\ov d}\big)+D_{\ov d}F_{\un b}{}^{\ov a\ov b}\big(-\tfrac{1}{4}D_{\un a}F^{\un d\ov c\ov d}+\tfrac{1}{2}D^{\un d}F_{\un a}{}^{\ov c\ov d}\big)+\tfrac{1}{2}F_{\ov d\un a}{}^{\un d}D^{\ov d}D^{\ov c}F_{\un b}{}^{\ov a\ov b}+\tfrac{1}{2}F_{\ov d\un b}{}^{\un d}D^{\ov d}D^{\ov c}F_{\un a}{}^{\ov a\ov b}+D^{\ov c}F_{\un b}{}^{\ov a}{}_{\ov d}D^{\un d}F_{\un a}{}^{\ov b\ov d}\big]$\allowbreak\ 
$+G_{\ov a\ov b\un b\ov c\un d}\big[-2G^{\ov a\ov b}{}_{\un a}{}^{\ov c\un d}+2G^{\ov a\ov c}{}_{\un a}{}^{\ov b\un d}+2\tilde G^{\ov c\ov b}{}_{\un a}{}^{\ov a\un d}-\tilde G^{\ov c\ov b\un d\ov a}{}_{\un a}-2G^{\un d\ov b\ov c\ov a}{}_{\un a}+\tfrac{1}{2}G_{\un a}{}^{\ov a\un d\ov b\ov c}+G^{\un d\ov a}{}_{\un a}{}^{\ov c\ov b}\big]$\allowbreak\ 
$+G_{\ov a\ov b\un d\ov c\un a}\big[-\tilde G^{\ov c\ov b}{}_{\un b}{}^{\ov a\un d}+\tilde G^{\ov c\ov b\un d\ov a}{}_{\un b}-\tfrac{1}{2}G_{\un b}{}^{\ov b\ov c\ov a\un d}+G^{\un d\ov b\ov c\ov a}{}_{\un b}-\tfrac{1}{2}G_{\un b}{}^{\ov a\un d\ov b\ov c}+G^{\un d\ov a}{}_{\un b}{}^{\ov b\ov c}\big]$\allowbreak\ 
$+F_{\ov a\un d\un e}\big[G_{\ov b\un a\ov c}{}^{\un d}\big(-\tfrac{1}{2}D_{\un b}D^{\ov a}F^{\un e\ov b\ov c}+D^{\un e}D^{\ov a}F_{\un b}{}^{\ov b\ov c}\big)+G_{\ov b\un a}{}^{\un d}\big(\tfrac{1}{4}D_{\un b}F^{\un e\ov a\ov b}-\tfrac{1}{2}D^{\un e}F_{\un b}{}^{\ov a\ov b}\big)-D^{\un e}F_{\un b\ov b\ov c}G^{\ov a\ov c}{}_{\un a}{}^{\ov b\un d}\big]$\allowbreak\ 
$+G_{\un d\un e}\big[D_{\un a}F^{\un d}{}_{\ov a\ov b}\big(\tfrac{1}{16}D_{\un b}F^{\un e\ov a\ov b}-\tfrac{1}{8}D^{\un e}F_{\un b}{}^{\ov a\ov b}\big)+D^{\un d}F_{\un a\ov a\ov b}\big(-\tfrac{1}{8}D_{\un b}F^{\un e\ov a\ov b}+\tfrac{1}{4}D^{\un e}F_{\un b}{}^{\ov a\ov b}\big)+\tfrac{1}{2}D_{\ov a}F_{\ov b\un a}{}^{\un d}D^{\ov a}F^{\ov b}{}_{\un b}{}^{\un e}\big]$\allowbreak\ 
$+F_{\ov a\un b\un d}\big[G^{\ov a}{}_{\ov b\un e\ov c}{}^{\un d}\big(-D_{\un a}F^{\un e\ov b\ov c}+2D^{\un e}F_{\un a}{}^{\ov b\ov c}\big)+G_{\ov b\un e}{}^{\un d}\big(\tfrac{1}{4}D_{\un a}F^{\un e\ov a\ov b}-\tfrac{1}{2}D^{\un e}F_{\un a}{}^{\ov a\ov b}\big)\big]$\allowbreak\ 
$+\tilde G_{\ov a\ov b\un a\ov c\un d}\big[\tfrac{1}{2}\tilde G^{\ov b\ov a}{}_{\un b}{}^{\ov c\un d}-\tfrac{1}{4}G_{\un b}{}^{\ov b\ov a\ov c\un d}-\tfrac{1}{4}G_{\un b}{}^{\ov c\un d\ov b\ov a}+\tfrac{1}{2}G^{\un d\ov c}{}_{\un b}{}^{\ov b\ov a}\big]$\allowbreak\ 
$+G_{\un a\ov a\un d\ov b\un e}\big[-\tfrac{1}{2}G_{\un b}{}^{\ov b\un e\ov a\un d}+\tfrac{1}{4}G^{\un d\ov b\un e\ov a}{}_{\un b}+G^{\un e\ov b}{}_{\un b}{}^{\ov a\un d}-\tfrac{1}{2}G^{\un e\ov b\un d\ov a}{}_{\un b}\big]$\allowbreak\ 
$+G_{\un d\ov a\un a\ov b\un e}\big[G_{\un b}{}^{\ov b\un e\ov a\un d}-\tfrac{1}{2}G^{\un d\ov b\un e\ov a}{}_{\un b}-2G^{\un e\ov b}{}_{\un b}{}^{\ov a\un d}+G^{\un e\ov b\un d\ov a}{}_{\un b}\big]$\allowbreak\ 
$+G_{\un d\ov a\un e\ov b\un a}\big[\tfrac{1}{4}G_{\un b}{}^{\ov b\un d\ov a\un e}-\tfrac{1}{2}G_{\un b}{}^{\ov b\un e\ov a\un d}-\tfrac{1}{2}G^{\un d\ov b}{}_{\un b}{}^{\ov a\un e}+G^{\un e\ov b}{}_{\un b}{}^{\ov a\un d}\big]$\allowbreak\ 
$+G_{\ov a\ov b\un a\ov c\un d}\big[-2G^{\un d\ov b\ov c\ov a}{}_{\un b}+\tfrac{1}{2}G_{\un b}{}^{\ov a\un d\ov b\ov c}+G^{\un d\ov a}{}_{\un b}{}^{\ov c\ov b}\big]$\allowbreak\ 
$+\tilde G_{\ov a\ov b\un b\ov c\un d}\big[-\tfrac{1}{4}G_{\un a}{}^{\ov b\ov a\ov c\un d}-\tfrac{1}{4}G_{\un a}{}^{\ov c\un d\ov b\ov a}+\tfrac{1}{2}G^{\un d\ov c}{}_{\un a}{}^{\ov b\ov a}\big]$\allowbreak\ 
$+G_{\ov a\ov b\ov c\ov d\un a}\big[-G^{\ov a\ov c\ov b\ov d}{}_{\un b}-G^{\ov d\ov c\ov b\ov a}{}_{\un b}\big]$\allowbreak\ 
$+\tilde G_{\ov a\ov b\un d\ov c\un a}\big[\tfrac{1}{4}G_{\un b}{}^{\ov c\un d\ov b\ov a}-\tfrac{1}{2}G^{\un d\ov c}{}_{\un b}{}^{\ov b\ov a}\big]$\allowbreak\ 
$+\tilde G_{\ov a\ov b\un d\ov c\un b}\big[\tfrac{1}{4}G_{\un a}{}^{\ov c\un d\ov b\ov a}-\tfrac{1}{2}G^{\un d\ov c}{}_{\un a}{}^{\ov b\ov a}\big]$\allowbreak\ 
$+G_{\un a\un d\un e}\big[-\tfrac{1}{16}G_{\un b}{}^{\un e\un d}+\tfrac{1}{8}G^{\un e}{}_{\un b}{}^{\un d}\big]$\allowbreak\ 
$+G_{\un d\un a\un e}\big[\tfrac{1}{8}G_{\un b}{}^{\un e\un d}-\tfrac{1}{4}G^{\un e}{}_{\un b}{}^{\un d}\big]$\allowbreak\ 
$+2F_{\un a\un d\un e}D_{\ov a}F_{\un b\ov b\ov c}G^{\ov a\ov b\un d\ov c\un e}$\allowbreak\ 
$-\tfrac{1}{4}G_{\ov a\un a\un d}G^{\ov a}{}_{\un b}{}^{\un d}$
\end{flushleft}

\medskip\noindent\textit{Terms with 5 fluxes and 1 derivative (175 terms).}\nopagebreak
\begin{flushleft}\scriptsize
$F_{\un d\ov a\ov b}\big[G^{\ov b}{}_{\un e\ov c\un a}\big(\tfrac{1}{2}F_{\un b}{}^{\un e}{}_{\un f}D^{\un f}F^{\un d\ov a\ov c}+G^{\un d\ov c\ov a}{}_{\un b}{}^{\un e}-G_{\un b}{}^{\ov c\un d\ov a\un e}+\tfrac{1}{2}G_{\un b}{}^{\ov c\un e\ov a\un d}+G^{\un d\ov c}{}_{\un b}{}^{\ov a\un e}-G^{\un d\ov c\un e\ov a}{}_{\un b}-G^{\un e\ov c}{}_{\un b}{}^{\ov a\un d}+G^{\un e\ov c\un d\ov a}{}_{\un b}\big)+G^{\ov b}{}_{\un a\ov c\un e}\big(\tfrac{3}{2}F_{\ov d\un b}{}^{\un e}D^{\ov d}F^{\un d\ov a\ov c}-2G^{\un e\ov c\ov a}{}_{\un b}{}^{\un d}-\tfrac{3}{4}G_{\un b}{}^{\ov c\un e\ov a\un d}+G^{\un d\ov c}{}_{\un b}{}^{\ov a\un e}-G^{\un e\ov a\un d\ov c}{}_{\un b}+2G^{\un e\ov c}{}_{\un b}{}^{\ov a\un d}-3G^{\un e\ov c\un d\ov a}{}_{\un b}\big)+G_{\ov c\un b}{}^{\un d}{}_{\un e}\big(-G^{\ov c\ov b}{}_{\un a}{}^{\ov a\un e}-\tilde G^{\ov b\ov a}{}_{\un a}{}^{\ov c\un e}+\tfrac{1}{4}G_{\un a}{}^{\ov b\ov a\ov c\un e}-\tfrac{1}{2}G^{\un e\ov b\ov a\ov c}{}_{\un a}+\tfrac{1}{4}G_{\un a}{}^{\ov c\un e\ov b\ov a}-\tfrac{1}{2}G^{\un e\ov c}{}_{\un a}{}^{\ov b\ov a}\big)+G_{\ov c\un e\un a}{}^{\un d}\big(-\tfrac{1}{2}\tilde G^{\ov b\ov a}{}_{\un b}{}^{\ov c\un e}+\tfrac{1}{4}G_{\un b}{}^{\ov b\ov a\ov c\un e}-\tfrac{1}{2}G^{\un e\ov b\ov a\ov c}{}_{\un b}+\tfrac{1}{4}G_{\un b}{}^{\ov c\un e\ov b\ov a}-\tfrac{1}{2}G^{\un e\ov c}{}_{\un b}{}^{\ov b\ov a}\big)+G_{\ov c\un e\un b}{}^{\un d}\big(-\tfrac{1}{2}\tilde G^{\ov b\ov a}{}_{\un a}{}^{\ov c\un e}+\tfrac{1}{4}G_{\un a}{}^{\ov b\ov a\ov c\un e}-\tfrac{1}{2}G^{\un e\ov b\ov a\ov c}{}_{\un a}+\tfrac{1}{4}G_{\un a}{}^{\ov c\un e\ov b\ov a}-\tfrac{1}{2}G^{\un e\ov c}{}_{\un a}{}^{\ov b\ov a}\big)+F_{\ov c\un b\un e}\big(2F_{\un a}{}^{\un d}{}_{\un f}G^{\ov c\ov b\un f\ov a\un e}+\tfrac{1}{2}D^{\ov c}F_{\un a}{}^{\un d}{}_{\un f}G^{\ov a\un e\ov b\un f}%
-\tfrac{3}{2}D^{\ov c}F^{\un d\ov b}{}_{\ov d}G^{\ov a\un e\ov d}{}_{\un a}-\tfrac{1}{2}D^{\un e}F^{\un d\ov a}{}_{\ov d}G^{\ov b\ov d\ov c}{}_{\un a}\big)+G^{\ov a}{}_{\ov c\ov d\un a}\big(\tfrac{3}{2}G^{\ov d\ov b\un d\ov c}{}_{\un b}+2G^{\ov d\ov c}{}_{\un b}{}^{\ov b\un d}-G^{\un d\ov d}{}_{\un b}{}^{\ov b\ov c}\big)+G^{\ov b}{}_{\ov c\ov d\un a}\big(2G^{\ov d\ov a}{}_{\un b}{}^{\ov c\un d}-2G^{\un d\ov c\ov a\ov d}{}_{\un b}+\tfrac{1}{2}G_{\un b}{}^{\ov d\un d\ov c\ov a}\big)+G_{\ov c}{}^{\ov b}{}_{\un a}{}^{\ov a}{}_{\un e}\big(2G^{\ov c\un d}{}_{\un b}{}^{\un e}-\tfrac{1}{2}\tilde G^{\ov c}{}_{\un b}{}^{\un d\un e}+\tilde G^{\ov c\un e}{}_{\un b}{}^{\un d}\big)+G^{\ov a}{}_{\un e\ov c\un a}\big(G_{\un b}{}^{\ov b\ov c\un d\un e}+G^{\un e\ov b\ov c}{}_{\un b}{}^{\un d}+G^{\un d\ov b\un e\ov c}{}_{\un b}\big)+G_{\ov c\un a}{}^{\un d}{}_{\un e}\big(\tfrac{1}{2}\tilde G^{\ov b\ov a\un e\ov c}{}_{\un b}+\tfrac{1}{4}G_{\un b}{}^{\ov c\un e\ov b\ov a}-\tfrac{1}{2}G^{\un e\ov c}{}_{\un b}{}^{\ov b\ov a}\big)+F_{\un e\ov c\ov d}G^{\ov a}{}_{\un b}{}^{\ov d}{}_{\un a}\{-2D^{\un d}F^{\un e\ov b\ov c}+2D^{\un e}F^{\un d\ov b\ov c}\}+G^{\ov a}{}_{\un b}{}^{\ov b}{}_{\un e}\big(\tfrac{3}{16}G_{\un a}{}^{\un e\un d}-\tfrac{1}{2}G^{\un e}{}_{\un a}{}^{\un d}\big)+G^{\ov a}{}_{\un b\ov c\un e}\big(\tfrac{3}{4}G_{\un a}{}^{\ov c\un e\ov b\un d}-2G^{\un e\ov c}{}_{\un a}{}^{\ov b\un d}\big)+G^{\ov a}{}_{\un e}{}^{\ov b}{}_{\un a}\big(\tfrac{3}{16}G_{\un b}{}^{\un d\un e}+\tfrac{1}{2}G^{\un e}{}_{\un b}{}^{\un d}\big)+G^{\ov b}{}_{\un b\ov c\un e}\big(-\tfrac{1}{2}F_{\un a}{}^{\un e}{}_{\un f}D^{\un f}F^{\un d\ov a\ov c}-2G^{\un d\ov c\ov a}{}_{\un a}{}^{\un e}\big)+G^{\ov b\un d}{}_{\ov c\un e}\big(-\tfrac{5}{4}G_{\un a}{}^{\ov c\un e\ov a}{}_{\un b}+2G^{\un e\ov c}{}_{\un a}{}^{\ov a}{}_{\un b}\big)%
+G^{\ov b}{}_{\un e\ov c}{}^{\un d}\big(-G_{\un a}{}^{\ov a\un e\ov c}{}_{\un b}+G^{\un e\ov a}{}_{\un a}{}^{\ov c}{}_{\un b}\big)-\tfrac{1}{2}F_{\ov c\un a\un e}D^{\ov c}F_{\ov d\un b}{}^{\un d}G^{\ov a\ov b\ov d\un e}+\tfrac{1}{2}G_{\ov c}{}^{\ov b\ov a}{}_{\ov d}{}^{\un d}G^{\ov c}{}_{\un a}{}^{\ov d}{}_{\un b}+\tfrac{1}{4}G^{\ov a\ov b}{}_{\ov c\un a}G^{\ov c}{}_{\un b}{}^{\un d}+\tfrac{1}{4}G^{\ov a\ov b}{}_{\ov c\un b}G^{\ov c}{}_{\un a}{}^{\un d}-2G^{\ov a}{}_{\ov c\ov d\un b}G^{\ov d\ov b}{}_{\un a}{}^{\ov c\un d}-G_{\ov c}{}^{\ov b\un d\ov a}{}_{\un e}G^{\ov c}{}_{\un a\un b}{}^{\un e}-\tfrac{1}{2}\tilde G^{\ov b\ov a}{}_{\un a\ov c\un e}\tilde G^{\ov c\un d}{}_{\un b}{}^{\un e}+\tfrac{1}{2}\tilde G^{\ov b\ov a}{}_{\un e\ov c\un b}\tilde G^{\ov c\un d}{}_{\un a}{}^{\un e}\big]$\allowbreak\ 
$+G_{\ov a\un d\ov b\un e}\big[F_{\un b}{}^{\ov a}{}_{\ov c}\big(G_{\un a}{}^{\ov b\ov c\un d\un e}-G^{\un d\ov b\ov c}{}_{\un a}{}^{\un e}-G^{\un e\ov b\ov c}{}_{\un a}{}^{\un d}+\tfrac{1}{2}G_{\un a}{}^{\ov c\un d\ov b\un e}+G^{\un d\ov b}{}_{\un a}{}^{\ov c\un e}-G^{\un d\ov c}{}_{\un a}{}^{\ov b\un e}\big)+F_{\ov c\un b}{}^{\un e}\big(\tfrac{1}{2}F^{\ov c}{}_{\un a\un f}D^{\un f}F^{\un d\ov a\ov b}+2G^{\ov c\ov b}{}_{\un a}{}^{\ov a\un d}+2G^{\un d\ov b\ov a\ov c}{}_{\un a}-\tfrac{1}{2}G_{\un a}{}^{\ov c\un d\ov b\ov a}-G^{\un d\ov c}{}_{\un a}{}^{\ov a\ov b}\big)+D_{\ov c}F_{\un b}{}^{\ov a\ov b}\big(-G^{\ov c}{}_{\un a}{}^{\un d\un e}-2G^{\ov c\un e}{}_{\un a}{}^{\un d}-\tfrac{1}{2}\tilde G^{\ov c}{}_{\un a}{}^{\un d\un e}-\tilde G^{\ov c\un d}{}_{\un a}{}^{\un e}\big)+F_{\un a}{}^{\un d}{}_{\un f}\big(-G_{\un b}{}^{\ov b\un e\ov a\un f}+2G^{\un e\ov b}{}_{\un b}{}^{\ov a\un f}+\tfrac{1}{2}G^{\un f\ov b\un e\ov a}{}_{\un b}\big)+F_{\un b}{}^{\un e}{}_{\un f}\big(-G_{\un a}{}^{\ov a\un d\ov b\un f}+2G^{\un d\ov a}{}_{\un a}{}^{\ov b\un f}\big)+D_{\un b}F^{\un d\ov a}{}_{\ov c}\big(\tfrac{3}{2}G^{\ov b}{}_{\un a}{}^{\ov c\un e}-\tfrac{5}{4}G^{\ov b\un e\ov c}{}_{\un a}\big)+D^{\un d}F_{\un b}{}^{\ov a}{}_{\ov c}\big(-3G^{\ov b}{}_{\un a}{}^{\ov c\un e}+2G^{\ov b\un e\ov c}{}_{\un a}\big)+G^{\ov b}{}_{\un b\ov c}{}^{\un e}\big(\tfrac{3}{2}D_{\un a}F^{\un d\ov a\ov c}-3D^{\un d}F_{\un a}{}^{\ov a\ov c}\big)+G_{\un a}{}^{\un e}\big(-\tfrac{1}{4}D_{\un b}F^{\un d\ov a\ov b}+\tfrac{1}{2}D^{\un d}F_{\un b}{}^{\ov a\ov b}\big)+G_{\un b}{}^{\un e}\big(-\tfrac{1}{4}D_{\un a}F^{\un d\ov a\ov b}+\tfrac{1}{2}D^{\un d}F_{\un a}{}^{\ov a\ov b}\big)+F^{\un d\un e}{}_{\un f}G^{\un f\ov a}{}_{\un a}{}^{\ov b}{}_{\un b}-D^{\un d}F_{\un a}{}^{\un e}{}_{\un f}G^{\ov a}{}_{\un b}{}^{\ov b\un f}%
+D^{\un d}F^{\un e\ov a}{}_{\ov c}G^{\ov b}{}_{\un b}{}^{\ov c}{}_{\un a}-D_{\un f}F_{\un b}{}^{\un d\un e}G^{\ov a\un f\ov b}{}_{\un a}-\tfrac{1}{2}D_{\ov c}F_{\un b}{}^{\un d\un e}G^{\ov a\ov b\ov c}{}_{\un a}+D_{\ov c}F^{\un e\ov a\ov b}G^{\ov c}{}_{\un b\un a}{}^{\un d}\big]$\allowbreak\ 
$+G_{\ov a\un a\ov b\un d}\big[F_{\ov c}{}^{\un d}{}_{\un e}\big(2G^{\ov c\ov a\un e\ov b}{}_{\un b}-\tilde G^{\ov a\ov b}{}_{\un b}{}^{\ov c\un e}-\tfrac{1}{2}G_{\un b}{}^{\ov b\ov a\ov c\un e}+G^{\un e\ov b\ov a\ov c}{}_{\un b}-\tfrac{1}{2}G_{\un b}{}^{\ov c\un e\ov b\ov a}+G^{\un e\ov c}{}_{\un b}{}^{\ov b\ov a}\big)+D_{\ov c}F_{\un e}{}^{\ov a\ov b}\big(-2G^{\ov c}{}_{\un b}{}^{\un d\un e}-G^{\ov c\un e}{}_{\un b}{}^{\un d}-\tilde G^{\ov c\un d}{}_{\un b}{}^{\un e}\big)+G^{\ov b}{}_{\un b\ov c\un e}\big(-D^{\un d}F^{\un e\ov a\ov c}+3D^{\un e}F^{\un d\ov a\ov c}\big)+G_{\un b\un e}\big(-\tfrac{1}{2}D^{\un d}F^{\un e\ov a\ov b}+\tfrac{1}{4}D^{\un e}F^{\un d\ov a\ov b}\big)+G^{\un d}{}_{\un e}\big(\tfrac{5}{16}D_{\un b}F^{\un e\ov a\ov b}-\tfrac{1}{2}D^{\un e}F_{\un b}{}^{\ov a\ov b}\big)+\tfrac{1}{2}F^{\ov a}{}_{\un b\un e}G^{\ov b\un d\un e}-F^{\ov a\un d}{}_{\un e}G^{\ov b}{}_{\un b}{}^{\un e}+\tfrac{1}{2}F_{\un b\un e\un f}G^{\un e\ov b\un d\ov a\un f}+F^{\un d}{}_{\un e\un f}G^{\un e\ov a}{}_{\un b}{}^{\ov b\un f}+\tfrac{1}{2}D^{\ov a}F_{\un b\ov c\ov d}G^{\ov c\ov d\ov b\un d}-D^{\ov a}F^{\un d}{}_{\ov c\ov d}G^{\ov c\ov d\ov b}{}_{\un b}-3D_{\ov c}F^{\un d\ov a}{}_{\ov d}G^{\ov b\ov d\ov c}{}_{\un b}\big]$\allowbreak\ 
$+G_{\ov a\ov b\ov c\un d}\big[F_{\un b}{}^{\ov a}{}_{\ov d}\big(\tfrac{1}{2}G_{\un a}{}^{\ov b\ov d\ov c\un d}-G^{\un d\ov b\ov d\ov c}{}_{\un a}+\tfrac{1}{2}G_{\un a}{}^{\ov c\un d\ov b\ov d}-G^{\un d\ov c}{}_{\un a}{}^{\ov b\ov d}\big)+F_{\ov d\un a}{}^{\un d}\big(\tfrac{1}{2}G^{\ov c\ov b\ov a\ov d}{}_{\un b}+\tfrac{1}{2}G^{\ov d\ov b\ov a\ov c}{}_{\un b}\big)+F_{\ov d\un b}{}^{\un d}\big(\tfrac{1}{2}G^{\ov c\ov b\ov a\ov d}{}_{\un a}+\tfrac{1}{2}G^{\ov d\ov b\ov a\ov c}{}_{\un a}\big)+G^{\ov a\ov b}{}_{\ov d\un a}\big(\tfrac{1}{4}D_{\un b}F^{\un d\ov c\ov d}-\tfrac{1}{2}D^{\un d}F_{\un b}{}^{\ov c\ov d}\big)+G^{\ov a\ov b}{}_{\ov d\un b}\big(\tfrac{1}{4}D_{\un a}F^{\un d\ov c\ov d}-\tfrac{1}{2}D^{\un d}F_{\un a}{}^{\ov c\ov d}\big)-F^{\ov c}{}_{\un b\un e}G^{\un d\ov b}{}_{\un a}{}^{\ov a\un e}+\tfrac{1}{4}D^{\ov c}F_{\un b}{}^{\ov a\ov b}G_{\un a}{}^{\un d}-D^{\ov c}F^{\un d\ov b}{}_{\ov d}G^{\ov a}{}_{\un b}{}^{\ov d}{}_{\un a}-D^{\un d}F_{\un b}{}^{\ov b}{}_{\ov d}G^{\ov a\ov d\ov c}{}_{\un a}\big]$\allowbreak\ 
$+G_{\ov a\un b\ov b\un d}\big[D_{\ov c}F_{\un e}{}^{\ov a\ov b}\big(-2G^{\ov c}{}_{\un a}{}^{\un d\un e}-G^{\ov c\un e}{}_{\un a}{}^{\un d}-\tilde G^{\ov c\un d}{}_{\un a}{}^{\un e}\big)+G_{\un a\un e}\big(-\tfrac{1}{2}D^{\un d}F^{\un e\ov a\ov b}+\tfrac{1}{4}D^{\un e}F^{\un d\ov a\ov b}\big)+\tfrac{1}{2}F^{\ov b\un d}{}_{\un e}G^{\ov a}{}_{\un a}{}^{\un e}+F_{\ov c}{}^{\un d}{}_{\un e}\tilde G^{\ov b\ov a}{}_{\un a}{}^{\ov c\un e}-D^{\ov a}F^{\un d}{}_{\ov c\ov d}G^{\ov c\ov d\ov b}{}_{\un a}+\tfrac{1}{2}D^{\ov b}F^{\un d}{}_{\ov c\ov d}G^{\ov c\ov d\ov a}{}_{\un a}-3D_{\ov c}F^{\un d\ov a}{}_{\ov d}G^{\ov b\ov d\ov c}{}_{\un a}+\tfrac{3}{2}D_{\ov c}F^{\un d\ov b}{}_{\ov d}G^{\ov a\ov d\ov c}{}_{\un a}\big]$\allowbreak\ 
$+G_{\un d\un e}\big[F_{\un a}{}^{\un d}{}_{\un f}\big(-\tfrac{1}{8}G_{\un b}{}^{\un e\un f}+\tfrac{1}{4}G^{\un e}{}_{\un b}{}^{\un f}\big)+F_{\un b}{}^{\un e}{}_{\un f}\big(-\tfrac{1}{8}G_{\un a}{}^{\un d\un f}+\tfrac{1}{4}G^{\un d}{}_{\un a}{}^{\un f}\big)+F_{\un b\ov a\ov b}\big(\tfrac{5}{16}G_{\un a}{}^{\ov b\un d\ov a\un e}-\tfrac{1}{2}G^{\un d\ov b}{}_{\un a}{}^{\ov a\un e}\big)+\tfrac{1}{2}F_{\ov a\un b\un f}F_{\ov b}{}^{\un e\un f}D^{\ov a}F^{\ov b}{}_{\un a}{}^{\un d}\big]$\allowbreak\ 
$+F_{\ov a\un d\un e}\big[-G^{\ov a}{}_{\ov b}{}^{\un e}{}_{\ov c}{}^{\un d}G^{\ov b}{}_{\un b}{}^{\ov c}{}_{\un a}-\tfrac{1}{4}G^{\ov a}{}_{\un a}{}^{\un d}G_{\un b}{}^{\un e}-\tfrac{1}{2}G^{\ov a}{}_{\un a\un b\un f}G^{\un e\un f\un d}+\tfrac{1}{4}G^{\ov a}{}_{\un a}{}^{\un e}{}_{\un f}G_{\un b}{}^{\un f\un d}\big]$\allowbreak\ 
$+F_{\un b\un d\un e}\big[-2G_{\ov a\ov b\ov c\un a}G^{\ov c\ov a\un d\ov b\un e}-\tfrac{1}{2}G_{\ov a}{}^{\un d}{}_{\un f}G^{\ov a}{}_{\un a}{}^{\un e\un f}-\tfrac{1}{2}G_{\ov a}{}^{\un e}{}_{\un f}G^{\ov a\un d}{}_{\un a}{}^{\un f}\big]$\allowbreak\ 
$+F_{\un a\un d\un e}\big[\tfrac{1}{2}G_{\ov a\un b\un f}G^{\ov a\un d\un e\un f}-\tfrac{1}{2}G_{\ov a}{}^{\un e}{}_{\un f}G^{\ov a\un d}{}_{\un b}{}^{\un f}\big]$\allowbreak\ 
$+D_{\ov a}F_{\un d\ov b\ov c}\big[\tfrac{1}{4}G^{\ov b\ov c\ov a}{}_{\un a}G_{\un b}{}^{\un d}+\tfrac{1}{4}G^{\ov b\ov c\ov a}{}_{\un b}G_{\un a}{}^{\un d}\big]$
\end{flushleft}

\medskip\noindent\textit{Terms with 6 fluxes and 0 derivatives (67 terms).}\nopagebreak
\begin{flushleft}\scriptsize
$G_{\ov a\un d\ov b\un e}\big[F_{\un a}{}^{\un d}{}_{\un f}\big(-\tfrac{1}{2}F_{\un b}{}^{\ov a\ov b}G^{\un e\un f}-\tfrac{1}{2}F_{\un b}{}^{\ov a}{}_{\ov c}G^{\ov b\un e\ov c\un f}+F_{\un b}{}^{\un e}{}_{\un g}G^{\ov a\un f\ov b\un g}-F^{\un e\ov a}{}_{\ov c}G^{\ov b}{}_{\un b}{}^{\ov c\un f}+F^{\un e\un f}{}_{\un g}G^{\ov a}{}_{\un b}{}^{\ov b\un g}+\tfrac{1}{4}F^{\un f\ov a\ov b}G_{\un b}{}^{\un e}-\tfrac{3}{2}F^{\un f\ov a}{}_{\ov c}G^{\ov b}{}_{\un b}{}^{\ov c\un e}\big)+F^{\un d\ov a}{}_{\ov c}\big(-2F_{\un a}{}^{\un e}{}_{\un f}G^{\ov b\un f\ov c}{}_{\un b}+F_{\un b}{}^{\ov b}{}_{\ov d}G^{\ov c\un e\ov d}{}_{\un a}+\tfrac{1}{2}F_{\un b}{}^{\un e}{}_{\un f}G^{\ov b}{}_{\un a}{}^{\ov c\un f}+2F^{\un e\ov b}{}_{\ov d}G^{\ov c}{}_{\un b}{}^{\ov d}{}_{\un a}-2F_{\ov d\un b}{}^{\un e}G^{\ov b\ov c\ov d}{}_{\un a}\big)+F_{\un f}{}^{\ov a\ov b}\big(F_{\ov c\un b}{}^{\un e}\{-G^{\ov c}{}_{\un a}{}^{\un d\un f}-2G^{\ov c\un f}{}_{\un a}{}^{\un d}-\tfrac{1}{2}\tilde G^{\ov c}{}_{\un a}{}^{\un d\un f}\}+\tfrac{1}{4}F_{\un b}{}^{\un d\un f}G_{\un a}{}^{\un e}\big)+G^{\ov a}{}_{\un f\ov c\un a}\big(2F_{\un b}{}^{\ov b\ov c}F^{\un d\un e\un f}-\tfrac{3}{2}F_{\un b}{}^{\un d\un e}F^{\un f\ov b\ov c}-2F_{\un b}{}^{\un d\un f}F^{\un e\ov b\ov c}+F_{\un b}{}^{\un e\un f}F^{\un d\ov b\ov c}\big)+F_{\un b}{}^{\ov a\ov b}F_{\ov c}{}^{\un e}{}_{\un f}\{-G^{\ov c}{}_{\un a}{}^{\un d\un f}-\tfrac{1}{2}\tilde G^{\ov c\un d}{}_{\un a}{}^{\un f}\}+G^{\ov a\ov b}{}_{\ov c\un a}\big(\tfrac{1}{2}\tilde G^{\ov c}{}_{\un b}{}^{\un d\un e}+\tilde G^{\ov c\un d}{}_{\un b}{}^{\un e}\big)+F_{\un b}{}^{\un e}{}_{\un f}F^{\un d\un f}{}_{\un g}G^{\ov a\un g\ov b}{}_{\un a}+2F^{\un d\ov b}{}_{\ov c}F_{\ov d\un b}{}^{\un e}G^{\ov a\ov c\ov d}{}_{\un a}+G^{\ov a\ov b}{}_{\ov c\un b}\tilde G^{\ov c\un d}{}_{\un a}{}^{\un e}%
-G^{\ov a\ov b}{}_{\ov c}{}^{\un e}G^{\ov c}{}_{\un b\un a}{}^{\un d}+2G^{\ov a}{}_{\un b\ov c}{}^{\un d}G^{\ov b}{}_{\un a}{}^{\ov c\un e}+\tfrac{1}{2}G^{\ov a\un d\ov b}{}_{\un a}G_{\un b}{}^{\un e}+\tfrac{1}{2}G^{\ov a\un d\ov b}{}_{\un b}G_{\un a}{}^{\un e}-\tfrac{1}{2}G^{\ov a\un e\ov b}{}_{\un a}G_{\un b}{}^{\un d}-\tfrac{1}{2}G^{\ov a\un e\ov b}{}_{\un b}G_{\un a}{}^{\un d}-2G^{\ov a\un e}{}_{\ov c\un a}G^{\ov b\un d\ov c}{}_{\un b}+2G^{\ov a\un e}{}_{\ov c\un b}G^{\ov b}{}_{\un a}{}^{\ov c\un d}\big]$\allowbreak\ 
$+G_{\ov a\un a\ov b\un d}\big[F_{\un e}{}^{\ov a\ov b}\big(F_{\ov c}{}^{\un d}{}_{\un f}\{G^{\ov c}{}_{\un b}{}^{\un e\un f}+\tfrac{1}{2}\tilde G^{\ov c\un e}{}_{\un b}{}^{\un f}\}-\tfrac{1}{2}F_{\un b}{}^{\un d}{}_{\un f}G^{\un e\un f}-\tfrac{1}{4}F^{\un d\un e}{}_{\un f}G_{\un b}{}^{\un f}+\tfrac{1}{2}F^{\un d}{}_{\ov c\ov d}G^{\ov c\un e\ov d}{}_{\un b}\big)+F_{\un e}{}^{\ov a}{}_{\ov c}\big(F^{\un e\ov c}{}_{\ov d}\{3G^{\ov b}{}_{\un b}{}^{\ov d\un d}-G^{\ov b\un d\ov d}{}_{\un b}\}-2F^{\un d\un e}{}_{\un f}G^{\ov b\un f\ov c}{}_{\un b}\big)+G^{\ov a}{}_{\un e}{}^{\ov b}{}_{\un b}\big(F_{\ov c}{}^{\un d}{}_{\un f}F^{\ov c\un e\un f}-\tfrac{1}{2}G^{\un d\un e}\big)-3F^{\un d\ov a}{}_{\ov c}F_{\un e}{}^{\ov b}{}_{\ov d}G^{\ov c}{}_{\un b}{}^{\ov d\un e}+G^{\ov a\ov b}{}_{\ov c\un e}G^{\ov c\un e}{}_{\un b}{}^{\un d}-\tfrac{1}{2}G_{\ov c\ov d}{}^{\ov a}{}_{\un b}G^{\ov c\ov d\ov b\un d}+G_{\ov c\ov d}{}^{\ov a\un d}G^{\ov c\ov d\ov b}{}_{\un b}+\tfrac{1}{2}G^{\ov a}{}_{\un b}{}^{\ov b}{}_{\un e}G^{\un d\un e}\big]$\allowbreak\ 
$+G_{\un d\un e}\big[G_{\ov a\un b}{}^{\un e}{}_{\un f}\big(-\tfrac{1}{2}G^{\ov a}{}_{\un a}{}^{\un d\un f}-G^{\ov a\un f}{}_{\un a}{}^{\un d}-\tfrac{1}{4}\tilde G^{\ov a\un d}{}_{\un a}{}^{\un f}\big)+G_{\ov a\un f\un a}{}^{\un d}\big(-\tfrac{1}{2}G^{\ov a\un f}{}_{\un b}{}^{\un e}-\tfrac{1}{2}\tilde G^{\ov a\un e}{}_{\un b}{}^{\un f}\big)+\tfrac{1}{8}F_{\un a}{}^{\un d}{}_{\un f}F_{\un b}{}^{\un e}{}_{\un g}G^{\un f\un g}-\tfrac{1}{4}G_{\ov a\un a}{}^{\un d}{}_{\un f}\tilde G^{\ov a\un e}{}_{\un b}{}^{\un f}-\tfrac{1}{2}G_{\ov a\un f\un b}{}^{\un d}\tilde G^{\ov a\un e}{}_{\un a}{}^{\un f}+\tfrac{1}{8}G_{\un a}{}^{\un e}G_{\un b}{}^{\un d}\big]$\allowbreak\ 
$+G_{\ov a\ov b\ov c\un d}\big[\tfrac{1}{2}F_{\ov d\un a}{}^{\un d}F^{\ov d}{}_{\un b\un e}G^{\ov a\ov b\ov c\un e}-\tfrac{1}{4}G^{\ov a\ov b\ov c}{}_{\un a}G_{\un b}{}^{\un d}-\tfrac{1}{4}G^{\ov a\ov b\ov c}{}_{\un b}G_{\un a}{}^{\un d}-\tfrac{1}{2}G^{\ov a\ov b}{}_{\ov d\un a}G^{\ov c\un d\ov d}{}_{\un b}+G^{\ov b}{}_{\ov d}{}^{\ov c\un d}G^{\ov a}{}_{\un b}{}^{\ov d}{}_{\un a}+G^{\ov a}{}_{\un b}{}^{\ov b}{}_{\un e}G^{\ov c\un d}{}_{\un a}{}^{\un e}\big]$\allowbreak\ 
$+F_{\un d\ov a\ov b}\big[-\tfrac{1}{4}F^{\un d}{}_{\un e\un f}G^{\ov a}{}_{\un b}{}^{\ov b\un f}G_{\un a}{}^{\un e}-\tfrac{1}{4}F^{\un d}{}_{\ov c\ov d}G^{\ov a\ov b}{}_{\ov e\un a}G^{\ov c\ov d\ov e}{}_{\un b}\big]$
\end{flushleft}

\paragraph*{The contraction $D_{\un c}\cE_{\tilde\mu\un a}\,\cE^{\tilde\mu}{}_{\un b}$ (1168 terms).} $b^{-3}\,\big[D_{\un c}\cE_{\tilde\mu\un a}\,\cE^{\tilde\mu}{}_{\un b}\big]^{(7)}$ is the sum of the following terms. As at second order, the index $\un c$ appears only on explicit derivatives, and $\big[D_{\ov c}\cE_{\tilde\mu\un a}\,\cE^{\tilde\mu}{}_{\un b}\big]^{(7)}$ is obtained by replacing $D_{\un c}$ with $D_{\ov c}$.

\medskip\noindent\textit{Terms with 2 fluxes and 5 derivatives (1 term).}\nopagebreak
\begin{flushleft}\scriptsize
$\tfrac{1}{2}D_{\ov a}D_{\ov b}F_{\un b\ov c\ov d}D_{\un c}D^{\ov a}D^{\ov b}F_{\un a}{}^{\ov c\ov d}$
\end{flushleft}

\medskip\noindent\textit{Terms with 3 fluxes and 4 derivatives (51 terms).}\nopagebreak
\begin{flushleft}\scriptsize
$D_{\ov a}F_{\un b\ov b\ov c}\big[D^{\ov a}F_{\un d}{}^{\ov b}{}_{\ov d}\big(-D_{\un c}D_{\un a}F^{\un d\ov c\ov d}+2D_{\un c}D^{\un d}F_{\un a}{}^{\ov c\ov d}\big)+D_{\un c}F_{\un d}{}^{\ov a}{}_{\ov d}\big(\tfrac{1}{4}D_{\un a}D^{\ov d}F^{\un d\ov b\ov c}-\tfrac{1}{2}D^{\un d}D^{\ov d}F_{\un a}{}^{\ov b\ov c}\big)+D_{\un c}F_{\un d}{}^{\ov b}{}_{\ov d}\big(-\tfrac{1}{2}D^{\ov a}D_{\un a}F^{\un d\ov c\ov d}+D^{\ov a}D^{\un d}F_{\un a}{}^{\ov c\ov d}\big)+D_{\un c}F_{\un d}{}^{\ov c}{}_{\ov d}\big(\tfrac{1}{2}D_{\un a}D^{\ov a}F^{\un d\ov b\ov d}-D^{\un d}D^{\ov a}F_{\un a}{}^{\ov b\ov d}\big)+D_{\ov d}F_{\un d}{}^{\ov b\ov c}\big(-\tfrac{1}{4}D_{\un c}D_{\un a}F^{\un d\ov a\ov d}+\tfrac{1}{2}D_{\un c}D^{\un d}F_{\un a}{}^{\ov a\ov d}\big)+D_{\un c}D^{\ov a}F_{\un d}{}^{\ov b}{}_{\ov d}\big(-D_{\un a}F^{\un d\ov c\ov d}+2D^{\un d}F_{\un a}{}^{\ov c\ov d}\big)+D_{\un c}D_{\ov d}F_{\un d}{}^{\ov b\ov c}\big(-\tfrac{1}{4}D_{\un a}F^{\un d\ov a\ov d}+\tfrac{1}{2}D^{\un d}F_{\un a}{}^{\ov a\ov d}\big)\big]$\allowbreak\ 
$+D_{\ov a}F_{\un d\ov b\ov c}\big[D_{\un c}F_{\un a}{}^{\ov a}{}_{\ov d}\big(-\tfrac{1}{4}D_{\un b}D^{\ov d}F^{\un d\ov b\ov c}+\tfrac{1}{2}D^{\un d}D^{\ov d}F_{\un b}{}^{\ov b\ov c}\big)+D_{\un c}F_{\un a}{}^{\ov b}{}_{\ov d}\big(\tfrac{1}{2}D_{\un b}D^{\ov a}F^{\un d\ov c\ov d}-D^{\un d}D^{\ov a}F_{\un b}{}^{\ov c\ov d}\big)+D_{\un c}F_{\ov d\un a}{}^{\un d}\big(-\tfrac{1}{2}D^{\ov a}D^{\ov d}F_{\un b}{}^{\ov b\ov c}-\tfrac{1}{2}D^{\ov d}D^{\ov a}F_{\un b}{}^{\ov b\ov c}\big)+D_{\un c}D^{\ov a}F_{\un a}{}^{\ov c}{}_{\ov d}\big(-D_{\un b}F^{\un d\ov b\ov d}+2D^{\un d}F_{\un b}{}^{\ov b\ov d}\big)+D_{\un c}D_{\ov d}F_{\un a}{}^{\ov b\ov c}\big(\tfrac{1}{4}D_{\un b}F^{\un d\ov a\ov d}-\tfrac{1}{2}D^{\un d}F_{\un b}{}^{\ov a\ov d}\big)\big]$\allowbreak\ 
$+F_{\un d\ov a\ov b}\big[D_{\un c}D^{\ov b}F_{\un a\ov c\ov d}\big(-\tfrac{1}{4}D_{\un b}D^{\ov a}F^{\un d\ov c\ov d}+\tfrac{1}{2}D^{\un d}D^{\ov a}F_{\un b}{}^{\ov c\ov d}\big)+D_{\un c}D_{\ov c}F_{\un a}{}^{\ov a}{}_{\ov d}\big(\tfrac{1}{2}D_{\un b}D^{\ov c}F^{\un d\ov b\ov d}-D^{\un d}D^{\ov c}F_{\un b}{}^{\ov b\ov d}\big)+D_{\un c}D_{\ov c}F_{\un a}{}^{\ov b}{}_{\ov d}\big(-\tfrac{1}{2}D^{\ov c}D_{\un b}F^{\un d\ov a\ov d}+D^{\ov c}D^{\un d}F_{\un b}{}^{\ov a\ov d}\big)-\tfrac{1}{2}D_{\ov c}F_{\ov d\un b}{}^{\un d}D_{\un c}D^{\ov c}D^{\ov d}F_{\un a}{}^{\ov a\ov b}-\tfrac{1}{2}D_{\un c}D_{\ov c}F_{\ov d\un a}{}^{\un d}D^{\ov c}D^{\ov d}F_{\un b}{}^{\ov a\ov b}\big]$\allowbreak\ 
$+D_{\un c}D_{\ov a}F_{\un d\ov b\ov c}\big[F_{\un b}{}^{\ov a}{}_{\ov d}\big(-\tfrac{1}{4}D_{\un a}D^{\ov d}F^{\un d\ov b\ov c}+\tfrac{1}{2}D^{\un d}D^{\ov d}F_{\un a}{}^{\ov b\ov c}\big)+F_{\un b}{}^{\ov b}{}_{\ov d}\big(\tfrac{1}{2}D_{\un a}D^{\ov a}F^{\un d\ov c\ov d}-D^{\un d}D^{\ov a}F_{\un a}{}^{\ov c\ov d}\big)+F_{\ov d\un a}{}^{\un d}\big(-\tfrac{1}{2}D^{\ov a}D^{\ov d}F_{\un b}{}^{\ov b\ov c}-\tfrac{1}{2}D^{\ov d}D^{\ov a}F_{\un b}{}^{\ov b\ov c}\big)\big]$\allowbreak\ 
$+D_{\un c}D_{\un a}D_{\ov a}F_{\un d\ov b\ov c}\big[\tfrac{1}{2}G^{\ov a\ov b\un d\ov c}{}_{\un b}+\tfrac{1}{2}G^{\ov a\ov c}{}_{\un b}{}^{\ov b\un d}+\tfrac{1}{4}\tilde G^{\ov c\ov b}{}_{\un b}{}^{\ov a\un d}-\tfrac{1}{4}\tilde G^{\ov c\ov b\un d\ov a}{}_{\un b}\big]$\allowbreak\ 
$+D_{\un c}D_{\un d}D_{\ov a}F_{\un a\ov b\ov c}\big[-G^{\ov a\ov b\un d\ov c}{}_{\un b}-G^{\ov a\ov c}{}_{\un b}{}^{\ov b\un d}-\tfrac{1}{2}\tilde G^{\ov c\ov b}{}_{\un b}{}^{\ov a\un d}+\tfrac{1}{2}\tilde G^{\ov c\ov b\un d\ov a}{}_{\un b}\big]$\allowbreak\ 
$+D_{\un c}D_{\ov a}D_{\ov b}F_{\un a\ov c\ov d}\big[\tfrac{1}{2}G^{\ov a\ov d\ov c\ov b}{}_{\un b}+\tfrac{1}{2}G^{\ov b\ov d\ov c\ov a}{}_{\un b}\big]$\allowbreak\ 
$+G_{\ov a\ov b\un b\ov c\un d}\big[-\tfrac{1}{2}D_{\un c}D^{\ov a}D_{\un a}F^{\un d\ov b\ov c}+D_{\un c}D^{\ov a}D^{\un d}F_{\un a}{}^{\ov b\ov c}\big]$\allowbreak\ 
$-\tfrac{1}{2}D_{\un c}F_{\un d\ov a\ov b}D_{\ov c}F_{\ov d\un a}{}^{\un d}D^{\ov c}D^{\ov d}F_{\un b}{}^{\ov a\ov b}$
\end{flushleft}

\medskip\noindent\textit{Terms with 4 fluxes and 3 derivatives (344 terms).}\nopagebreak
\begin{flushleft}\scriptsize
$F_{\un d\ov a\ov b}\big[D_{\un c}D_{\ov c}F_{\un a}{}^{\ov b}{}_{\ov d}\big(\tfrac{1}{2}F^{\ov c}{}_{\un b\un e}D^{\un e}F^{\un d\ov a\ov d}-2G^{\ov c\ov a}{}_{\un b}{}^{\ov d\un d}+2\tilde G^{\ov d\ov a}{}_{\un b}{}^{\ov c\un d}-\tilde G^{\ov d\ov a\un d\ov c}{}_{\un b}+2G^{\un d\ov d\ov a\ov c}{}_{\un b}-\tfrac{1}{2}G_{\un b}{}^{\ov c\un d\ov d\ov a}\big)+G_{\un c\ov c\un a}{}^{\ov a}{}_{\un e}\big(-\tfrac{1}{2}D_{\un b}D^{\un d}F^{\un e\ov b\ov c}+\tfrac{1}{4}D_{\un b}D^{\un e}F^{\un d\ov b\ov c}-\tfrac{1}{2}D^{\un e}D_{\un b}F^{\un d\ov b\ov c}+D^{\un e}D^{\un d}F_{\un b}{}^{\ov b\ov c}\big)+G_{\un c\ov c\un e}{}^{\ov b}{}_{\un b}\big(-\tfrac{1}{4}D_{\un a}D^{\un d}F^{\un e\ov a\ov c}-\tfrac{1}{4}D_{\un a}D^{\un e}F^{\un d\ov a\ov c}-\tfrac{1}{2}D^{\un e}D_{\un a}F^{\un d\ov a\ov c}+D^{\un e}D^{\un d}F_{\un a}{}^{\ov a\ov c}\big)+D_{\un c}D^{\ov b}F_{\un a\ov c\ov d}\big(-\tfrac{1}{4}G_{\un b}{}^{\ov d\ov c\ov a\un d}-\tfrac{1}{4}G_{\un b}{}^{\ov a\un d\ov d\ov c}+\tfrac{1}{2}G^{\un d\ov a}{}_{\un b}{}^{\ov d\ov c}\big)+D_{\un c}D_{\ov c}F_{\un a}{}^{\ov a}{}_{\ov d}\big(-\tfrac{3}{2}G^{\ov c\ov b\un d\ov d}{}_{\un b}-2G^{\ov c\ov d}{}_{\un b}{}^{\ov b\un d}+G^{\un d\ov c}{}_{\un b}{}^{\ov b\ov d}\big)+D_{\un c}D_{\ov c}F^{\un d\ov a}{}_{\ov d}\big(-\tfrac{1}{2}G^{\ov c\ov b}{}_{\un a}{}^{\ov d}{}_{\un b}-\tfrac{1}{2}G^{\ov c\ov d}{}_{\un a}{}^{\ov b}{}_{\un b}-\tfrac{1}{2}\tilde G^{\ov b\ov d}{}_{\un b}{}^{\ov c}{}_{\un a}\big)+G^{\ov b}{}_{\un b\ov c\un e}\big(-\tfrac{1}{4}D_{\un c}D_{\un a}D^{\un d}F^{\un e\ov a\ov c}-\tfrac{1}{2}D_{\un c}D^{\un e}D_{\un a}F^{\un d\ov a\ov c}+D_{\un c}D^{\un e}D^{\un d}F_{\un a}{}^{\ov a\ov c}\big)+G_{\un c}{}^{\ov b}{}_{\un a\ov c\un e}\big(-\tfrac{1}{4}D_{\un b}D^{\un d}F^{\un e\ov a\ov c}-\tfrac{1}{2}D^{\un e}D_{\un b}F^{\un d\ov a\ov c}%
+D^{\un e}D^{\un d}F_{\un b}{}^{\ov a\ov c}\big)+F_{\ov c\un a\un e}D_{\un c}D_{\ov d}F^{\un e\ov a\ov b}\{\tfrac{1}{2}D^{\ov c}F^{\ov d}{}_{\un b}{}^{\un d}+\tfrac{1}{2}D^{\ov d}F^{\ov c}{}_{\un b}{}^{\un d}\}+D_{\un b}D_{\ov c}F^{\un d\ov b}{}_{\ov d}\big(\tfrac{1}{2}G_{\un c}{}^{\ov d\ov a\ov c}{}_{\un a}+\tfrac{1}{2}G_{\un c}{}^{\ov c}{}_{\un a}{}^{\ov d\ov a}\big)+D_{\un c}D^{\ov a}F_{\un a\ov c\ov d}\big(-G^{\ov b\ov c\un d\ov d}{}_{\un b}-\tfrac{1}{2}\tilde G^{\ov d\ov c}{}_{\un b}{}^{\ov b\un d}\big)+D_{\un c}D_{\un a}F_{\un e}{}^{\ov a\ov b}\big(-\tfrac{1}{16}G_{\un b}{}^{\un d\un e}+\tfrac{1}{8}G^{\un d}{}_{\un b}{}^{\un e}\big)+D_{\un c}D_{\un a}F_{\un e}{}^{\ov a}{}_{\ov c}\big(-\tfrac{1}{2}G_{\un b}{}^{\ov b\un d\ov c\un e}+G^{\un d\ov b}{}_{\un b}{}^{\ov c\un e}\big)+D_{\un c}D_{\un a}F_{\un e}{}^{\ov b}{}_{\ov c}\big(\tfrac{1}{2}G^{\un d\ov a\un e\ov c}{}_{\un b}-\tfrac{1}{4}G^{\un e\ov a\un d\ov c}{}_{\un b}\big)+D_{\un c}D_{\un a}F_{\ov c}{}^{\un d}{}_{\un e}\big(\tfrac{1}{4}\tilde G^{\ov b\ov a}{}_{\un b}{}^{\ov c\un e}-\tfrac{1}{4}\tilde G^{\ov b\ov a\un e\ov c}{}_{\un b}\big)+D_{\un c}D_{\un e}F_{\un a}{}^{\ov a\ov b}\big(\tfrac{1}{8}G_{\un b}{}^{\un d\un e}-\tfrac{1}{4}G^{\un d}{}_{\un b}{}^{\un e}\big)+D_{\un c}D_{\un e}F_{\un a}{}^{\ov a}{}_{\ov c}\big(G_{\un b}{}^{\ov b\un d\ov c\un e}-2G^{\un d\ov b}{}_{\un b}{}^{\ov c\un e}\big)+D_{\un c}D_{\un e}F_{\un a}{}^{\ov b}{}_{\ov c}\big(-G^{\un d\ov a\un e\ov c}{}_{\un b}+\tfrac{1}{2}G^{\un e\ov a\un d\ov c}{}_{\un b}\big)+D_{\un c}D_{\un e}F_{\ov c\un a}{}^{\un d}\big(\tfrac{1}{2}\tilde G^{\ov b\ov a}{}_{\un b}{}^{\ov c\un e}-\tfrac{1}{2}\tilde G^{\ov b\ov a\un e\ov c}{}_{\un b}\big)+D_{\un c}D_{\ov c}F^{\un d\ov b}{}_{\ov d}\big(G^{\ov c\ov a}{}_{\un b}{}^{\ov d}{}_{\un a}-\tfrac{1}{2}\tilde G^{\ov d\ov a}{}_{\un a}{}^{\ov c}{}_{\un b}\big)%
+D_{\un c}D_{\ov c}F_{\ov d\un a}{}^{\un d}\big(-\tfrac{1}{2}G^{\ov c\ov b\ov a\ov d}{}_{\un b}-\tfrac{1}{2}G^{\ov d\ov b\ov a\ov c}{}_{\un b}\big)+D^{\un d}D_{\ov c}F_{\un b}{}^{\ov b}{}_{\ov d}\big(-G_{\un c}{}^{\ov d\ov a\ov c}{}_{\un a}-G_{\un c}{}^{\ov c}{}_{\un a}{}^{\ov d\ov a}\big)+D_{\ov c}D_{\un b}F^{\un d\ov a}{}_{\ov d}\big(\tfrac{1}{2}G_{\un c}{}^{\ov b\ov d\ov c}{}_{\un a}+\tfrac{1}{2}G_{\un c}{}^{\ov c}{}_{\un a}{}^{\ov b\ov d}\big)+D_{\ov c}D^{\un d}F_{\un b}{}^{\ov a}{}_{\ov d}\big(-G_{\un c}{}^{\ov b\ov d\ov c}{}_{\un a}-G_{\un c}{}^{\ov c}{}_{\un a}{}^{\ov b\ov d}\big)+D_{\un c}D_{\un a}D_{\ov c}F_{\un e}{}^{\ov a\ov b}\big(\tfrac{1}{4}G^{\ov c}{}_{\un b}{}^{\un d\un e}+\tfrac{1}{4}G^{\ov c\un e}{}_{\un b}{}^{\un d}\big)+D_{\un c}D_{\un e}D_{\ov c}F_{\un a}{}^{\ov a\ov b}\big(-\tfrac{1}{2}G^{\ov c}{}_{\un b}{}^{\un d\un e}-\tfrac{1}{2}G^{\ov c\un e}{}_{\un b}{}^{\un d}\big)+G_{\un c}{}^{\ov b}{}_{\un a\ov c\ov d}\big(\tfrac{1}{4}D_{\un b}D^{\ov a}F^{\un d\ov c\ov d}-\tfrac{1}{2}D^{\un d}D^{\ov a}F_{\un b}{}^{\ov c\ov d}\big)-\tfrac{1}{4}D_{\un c}D_{\ov c}F_{\un a}{}^{\ov a\ov b}G^{\ov c}{}_{\un b}{}^{\un d}\big]$\allowbreak\ 
$+D_{\ov a}F_{\un d\ov b\ov c}\big[D_{\un c}F_{\un a}{}^{\ov a}{}_{\ov d}\big(\tfrac{1}{4}F_{\un b}{}^{\un d}{}_{\un e}D^{\ov d}F^{\un e\ov b\ov c}+G^{\ov d\ov b\un d\ov c}{}_{\un b}+G^{\ov d\ov c}{}_{\un b}{}^{\ov b\un d}-\tfrac{1}{4}G_{\un b}{}^{\ov c\ov b\ov d\un d}+\tfrac{1}{2}G^{\un d\ov c\ov b\ov d}{}_{\un b}-\tfrac{1}{4}G_{\un b}{}^{\ov d\un d\ov c\ov b}+\tfrac{1}{2}G^{\un d\ov d}{}_{\un b}{}^{\ov c\ov b}\big)+D_{\un c}F_{\un a}{}^{\ov b}{}_{\ov d}\big(-\tfrac{1}{2}F_{\un b}{}^{\un d}{}_{\un e}D^{\ov a}F^{\un e\ov c\ov d}-\tfrac{1}{2}G_{\un b}{}^{\ov c\ov d\ov a\un d}+G^{\un d\ov c\ov d\ov a}{}_{\un b}-\tfrac{1}{2}G_{\un b}{}^{\ov a\un d\ov c\ov d}+G^{\un d\ov a}{}_{\un b}{}^{\ov c\ov d}\big)+D_{\ov d}F_{\un b}{}^{\ov b\ov c}\big(-\tfrac{1}{2}G_{\un c}{}^{\ov a\ov d}{}_{\un a}{}^{\un d}+G_{\un c}{}^{\ov a}{}_{\un a}{}^{\ov d\un d}-\tfrac{1}{4}G_{\un c}{}^{\ov a\un d\ov d}{}_{\un a}-\tfrac{1}{2}G_{\un c}{}^{\ov d}{}_{\un a}{}^{\ov a\un d}+\tfrac{1}{2}G_{\un c}{}^{\ov d\un d\ov a}{}_{\un a}\big)+D_{\un c}F_{\un a}{}^{\ov c}{}_{\ov d}\big(\tfrac{3}{2}G^{\ov a\ov d}{}_{\un b}{}^{\ov b\un d}-G^{\ov a\ov d\un d\ov b}{}_{\un b}+\tilde G^{\ov d\ov b}{}_{\un b}{}^{\ov a\un d}-\tilde G^{\ov d\ov b\un d\ov a}{}_{\un b}\big)+D^{\ov a}F_{\un b}{}^{\ov b}{}_{\ov d}\big(3G_{\un c}{}^{\ov c}{}_{\un a}{}^{\ov d\un d}-\tfrac{3}{2}G_{\un c}{}^{\ov d}{}_{\un a}{}^{\ov c\un d}+2G_{\un c}{}^{\ov d\un d\ov c}{}_{\un a}\big)+D_{\un c}F_{\un a}{}^{\un d}{}_{\un e}\big(\tfrac{1}{2}G^{\ov a\ov b\un e\ov c}{}_{\un b}+\tfrac{1}{2}\tilde G^{\ov c\ov b}{}_{\un b}{}^{\ov a\un e}-\tfrac{1}{4}\tilde G^{\ov c\ov b\un e\ov a}{}_{\un b}\big)+D_{\un c}F^{\un d\ov b}{}_{\ov d}\big(-\tfrac{1}{2}G^{\ov a\ov d}{}_{\un a}{}^{\ov c}{}_{\un b}-G^{\ov a\ov d}{}_{\un b}{}^{\ov c}{}_{\un a}+\tfrac{1}{2}\tilde G^{\ov c\ov d}{}_{\un a}{}^{\ov a}{}_{\un b}\big)%
+D_{\un c}F^{\un d\ov c}{}_{\ov d}\big(\tfrac{1}{2}G^{\ov a\ov b}{}_{\un a}{}^{\ov d}{}_{\un b}+G^{\ov a\ov b}{}_{\un b}{}^{\ov d}{}_{\un a}+\tfrac{1}{2}\tilde G^{\ov d\ov b}{}_{\un b}{}^{\ov a}{}_{\un a}\big)+D^{\ov a}F_{\un b}{}^{\ov b\ov c}\big(-\tfrac{1}{4}G_{\un c\un a}{}^{\un d}-\tfrac{1}{8}G_{\un c}{}^{\un d}{}_{\un a}\big)+D_{\un b}F^{\un d\ov a}{}_{\ov d}\big(\tfrac{1}{4}G_{\un c}{}^{\ov c\ov b\ov d}{}_{\un a}+\tfrac{1}{4}G_{\un c}{}^{\ov d}{}_{\un a}{}^{\ov c\ov b}\big)+D_{\un b}F^{\un d\ov b}{}_{\ov d}\big(G_{\un c}{}^{\ov c\ov d\ov a}{}_{\un a}+G_{\un c}{}^{\ov a}{}_{\un a}{}^{\ov c\ov d}\big)+D_{\un c}F_{\ov d\un a}{}^{\un d}\big(-G^{\ov a\ov c\ov b\ov d}{}_{\un b}-G^{\ov d\ov c\ov b\ov a}{}_{\un b}\big)+D^{\un d}F_{\un b}{}^{\ov a}{}_{\ov d}\big(-\tfrac{1}{2}G_{\un c}{}^{\ov c\ov b\ov d}{}_{\un a}-\tfrac{1}{2}G_{\un c}{}^{\ov d}{}_{\un a}{}^{\ov c\ov b}\big)+D^{\un d}F_{\un b}{}^{\ov b}{}_{\ov d}\big(-2G_{\un c}{}^{\ov c\ov d\ov a}{}_{\un a}-2G_{\un c}{}^{\ov a}{}_{\un a}{}^{\ov c\ov d}\big)+D_{\ov d}F_{\un a}{}^{\ov b\ov c}\big(-\tfrac{1}{4}G_{\un c}{}^{\ov a\un d\ov d}{}_{\un b}+\tfrac{1}{2}G_{\un c}{}^{\ov d\un d\ov a}{}_{\un b}\big)+D_{\un c}D_{\ov d}F_{\un a}{}^{\ov b\ov c}\big(G^{\ov a}{}_{\un b}{}^{\ov d\un d}-\tfrac{1}{2}G^{\ov a\un d\ov d}{}_{\un b}\big)+D_{\un c}D_{\ov d}F^{\un d\ov b\ov c}\big(-\tfrac{1}{4}G^{\ov a}{}_{\un a}{}^{\ov d}{}_{\un b}-\tfrac{1}{4}G^{\ov a}{}_{\un b}{}^{\ov d}{}_{\un a}\big)-\tfrac{1}{8}D^{\ov a}F_{\un a}{}^{\ov b\ov c}G_{\un c}{}^{\un d}{}_{\un b}-D^{\ov a}F_{\un a}{}^{\ov c}{}_{\ov d}G_{\un c}{}^{\ov d\un d\ov b}{}_{\un b}-2D^{\ov a}F_{\un b}{}^{\ov c}{}_{\ov d}G_{\un c}{}^{\ov d\ov b}{}_{\un a}{}^{\un d}+D^{\ov a}F^{\un d\ov c}{}_{\ov d}G_{\un c}{}^{\ov d}{}_{\un a}{}^{\ov b}{}_{\un b}-\tfrac{1}{2}D_{\un c}F^{\un d\ov a}{}_{\ov d}G^{\ov d\ov b}{}_{\un a}{}^{\ov c}{}_{\un b}%
-\tfrac{1}{2}D_{\ov d}F^{\un d\ov b\ov c}G_{\un c}{}^{\ov a}{}_{\un a}{}^{\ov d}{}_{\un b}-\tfrac{1}{4}D_{\un c}D^{\ov a}F_{\un a}{}^{\ov b\ov c}G_{\un b}{}^{\un d}-\tfrac{3}{2}D_{\un c}D^{\ov a}F_{\un a}{}^{\ov b}{}_{\ov d}G^{\ov c\un d\ov d}{}_{\un b}-3D_{\un c}D^{\ov a}F_{\un a}{}^{\ov c}{}_{\ov d}G^{\ov b}{}_{\un b}{}^{\ov d\un d}-\tfrac{1}{2}D_{\un c}D^{\ov a}F^{\un d\ov b}{}_{\ov d}G^{\ov c}{}_{\un b}{}^{\ov d}{}_{\un a}+\tfrac{1}{2}D_{\un c}D^{\ov a}F^{\un d\ov c}{}_{\ov d}G^{\ov b}{}_{\un a}{}^{\ov d}{}_{\un b}+\tfrac{1}{4}D_{\un c}D_{\un a}F_{\un e}{}^{\ov b\ov c}G^{\ov a}{}_{\un b}{}^{\un d\un e}-\tfrac{1}{2}D_{\un c}D^{\un d}F_{\un e}{}^{\ov b\ov c}G^{\ov a}{}_{\un b\un a}{}^{\un e}\big]$\allowbreak\ 
$+D_{\un c}F_{\un d\ov a\ov b}\big[D^{\ov b}F_{\un b\ov c\ov d}\big(-\tfrac{1}{4}G_{\un a}{}^{\ov d\ov c\ov a\un d}+\tfrac{1}{2}G^{\un d\ov d\ov c\ov a}{}_{\un a}-\tfrac{1}{4}G_{\un a}{}^{\ov a\un d\ov d\ov c}+\tfrac{1}{2}G^{\un d\ov a}{}_{\un a}{}^{\ov d\ov c}\big)+D_{\ov c}F_{\un b}{}^{\ov a}{}_{\ov d}\big(2G^{\ov c\ov b}{}_{\un a}{}^{\ov d\un d}-G^{\ov c\ov d}{}_{\un a}{}^{\ov b\un d}-G_{\un a}{}^{\ov c\un d\ov b\ov d}+G^{\un d\ov c}{}_{\un a}{}^{\ov b\ov d}\big)+G^{\ov a}{}_{\un e\ov c\un b}\big(-\tfrac{1}{2}D_{\un a}D^{\un d}F^{\un e\ov b\ov c}+\tfrac{1}{4}D_{\un a}D^{\un e}F^{\un d\ov b\ov c}-\tfrac{1}{2}D^{\un e}D_{\un a}F^{\un d\ov b\ov c}+D^{\un e}D^{\un d}F_{\un a}{}^{\ov b\ov c}\big)+D^{\ov a}F_{\un b\ov c\ov d}\big(G^{\ov b\ov c}{}_{\un a}{}^{\ov d\un d}-\tfrac{1}{2}G^{\ov b\ov c\un d\ov d}{}_{\un a}-\tfrac{1}{4}\tilde G^{\ov d\ov c}{}_{\un a}{}^{\ov b\un d}\big)+D_{\un a}F_{\ov c}{}^{\un d}{}_{\un e}\big(\tfrac{1}{2}G^{\ov c\ov a\un e\ov b}{}_{\un b}+\tfrac{1}{4}\tilde G^{\ov b\ov a}{}_{\un b}{}^{\ov c\un e}-\tfrac{1}{4}\tilde G^{\ov b\ov a\un e\ov c}{}_{\un b}\big)+D_{\un e}F^{\un d\ov a}{}_{\ov c}\big(\tfrac{1}{2}F_{\ov d\un a}{}^{\un e}D^{\ov d}F_{\un b}{}^{\ov b\ov c}+\tfrac{1}{4}G_{\un a}{}^{\ov b\un e\ov c}{}_{\un b}-\tfrac{1}{2}G^{\un e\ov b}{}_{\un a}{}^{\ov c}{}_{\un b}\big)+D_{\un e}F_{\ov c\un a}{}^{\un d}\big(G^{\ov c\ov a\un e\ov b}{}_{\un b}+\tfrac{1}{2}\tilde G^{\ov b\ov a}{}_{\un b}{}^{\ov c\un e}-\tfrac{1}{2}\tilde G^{\ov b\ov a\un e\ov c}{}_{\un b}\big)+D_{\un b}F_{\un e}{}^{\ov a\ov b}\big(-\tfrac{1}{16}G_{\un a}{}^{\un d\un e}+\tfrac{1}{8}G^{\un d}{}_{\un a}{}^{\un e}\big)+D_{\un b}F_{\un e}{}^{\ov a}{}_{\ov c}\big(-\tfrac{1}{2}G_{\un a}{}^{\ov b\un d\ov c\un e}+G^{\un d\ov b}{}_{\un a}{}^{\ov c\un e}\big)+D^{\un d}F_{\un e}{}^{\ov a}{}_{\ov c}\big(-\tfrac{1}{2}G_{\un a}{}^{\ov b\un e\ov c}{}_{\un b}%
+G^{\un e\ov b}{}_{\un a}{}^{\ov c}{}_{\un b}\big)+D_{\un e}F_{\un b}{}^{\ov a\ov b}\big(\tfrac{1}{8}G_{\un a}{}^{\un d\un e}-\tfrac{1}{4}G^{\un d}{}_{\un a}{}^{\un e}\big)+D_{\un e}F_{\un b}{}^{\ov a}{}_{\ov c}\big(G_{\un a}{}^{\ov b\un d\ov c\un e}-2G^{\un d\ov b}{}_{\un a}{}^{\ov c\un e}\big)+D_{\ov c}F_{\un b}{}^{\ov b}{}_{\ov d}\big(\tilde G^{\ov d\ov a}{}_{\un a}{}^{\ov c\un d}+2G^{\un d\ov d\ov a\ov c}{}_{\un a}\big)+D_{\ov c}F_{\ov d\un a}{}^{\un d}\big(-\tfrac{1}{2}G^{\ov c\ov b\ov a\ov d}{}_{\un b}-\tfrac{1}{2}G^{\ov d\ov b\ov a\ov c}{}_{\un b}\big)+G_{\ov c\ov d}{}^{\ov b}{}_{\un b}\big(\tfrac{1}{4}D_{\un a}D^{\ov a}F^{\un d\ov c\ov d}-\tfrac{1}{2}D^{\un d}D^{\ov a}F_{\un a}{}^{\ov c\ov d}\big)+G^{\ov b}{}_{\un b\ov c\un e}\big(-\tfrac{1}{2}D^{\un e}D_{\un a}F^{\un d\ov a\ov c}+D^{\un e}D^{\un d}F_{\un a}{}^{\ov a\ov c}\big)+G_{\ov c\un b}{}^{\un d}{}_{\un e}\big(\tfrac{1}{4}D_{\un a}D^{\ov c}F^{\un e\ov a\ov b}-\tfrac{1}{2}D^{\un e}D^{\ov c}F_{\un a}{}^{\ov a\ov b}\big)+G_{\ov c\un e\un a}{}^{\un d}\big(\tfrac{1}{4}D_{\un b}D^{\ov c}F^{\un e\ov a\ov b}-\tfrac{1}{2}D^{\un e}D^{\ov c}F_{\un b}{}^{\ov a\ov b}\big)+\tfrac{1}{4}D^{\ov b}F_{\un a\ov c\ov d}\tilde G^{\ov d\ov c}{}_{\un b}{}^{\ov a\un d}-\tfrac{1}{8}D_{\ov c}F_{\un a}{}^{\ov a\ov b}G^{\ov c}{}_{\un b}{}^{\un d}+D_{\ov c}F_{\un a}{}^{\ov b}{}_{\ov d}G^{\ov c\ov d}{}_{\un b}{}^{\ov a\un d}-\tfrac{1}{8}D_{\ov c}F_{\un b}{}^{\ov a\ov b}G^{\ov c}{}_{\un a}{}^{\un d}\big]$\allowbreak\ 
$+F_{\un b\ov a\ov b}\big[D_{\un c}D_{\un d}F_{\un e}{}^{\ov b}{}_{\ov c}\big(-\tfrac{1}{4}G_{\un a}{}^{\ov a\un d\ov c\un e}+\tfrac{1}{2}G_{\un a}{}^{\ov a\un e\ov c\un d}+\tfrac{1}{2}G^{\un d\ov a}{}_{\un a}{}^{\ov c\un e}-G^{\un e\ov a}{}_{\un a}{}^{\ov c\un d}\big)+D_{\un c}D_{\ov c}F_{\un d}{}^{\ov a}{}_{\ov d}\big(G^{\ov c\ov b\un d\ov d}{}_{\un a}+G^{\ov c\ov d}{}_{\un a}{}^{\ov b\un d}-\tfrac{1}{2}\tilde G^{\ov b\ov d}{}_{\un a}{}^{\ov c\un d}+\tilde G^{\ov b\ov d\un d\ov c}{}_{\un a}\big)+D_{\un c}D_{\ov c}F_{\un d}{}^{\ov b}{}_{\ov d}\big(\tfrac{1}{2}G_{\un a}{}^{\ov d\ov a\ov c\un d}-G^{\un d\ov d\ov a\ov c}{}_{\un a}+\tfrac{1}{2}G_{\un a}{}^{\ov c\un d\ov d\ov a}-G^{\un d\ov c}{}_{\un a}{}^{\ov d\ov a}\big)+G^{\ov b}{}_{\un d\ov c\un e}\big(-\tfrac{1}{4}D_{\un c}D_{\un a}D^{\un d}F^{\un e\ov a\ov c}+\tfrac{1}{2}D_{\un c}D_{\un a}D^{\un e}F^{\un d\ov a\ov c}+\tfrac{1}{2}D_{\un c}D^{\un d}D_{\un a}F^{\un e\ov a\ov c}-D_{\un c}D^{\un d}D^{\un e}F_{\un a}{}^{\ov a\ov c}\big)+G_{\un c}{}^{\ov b}{}_{\un d\ov c\un e}\big(-\tfrac{1}{4}D_{\un a}D^{\un d}F^{\un e\ov a\ov c}+\tfrac{1}{2}D_{\un a}D^{\un e}F^{\un d\ov a\ov c}+\tfrac{1}{2}D^{\un d}D_{\un a}F^{\un e\ov a\ov c}-D^{\un d}D^{\un e}F_{\un a}{}^{\ov a\ov c}\big)+D_{\un a}D_{\ov c}F_{\un d}{}^{\ov a}{}_{\ov d}\big(-\tfrac{1}{2}G_{\un c}{}^{\ov b\ov d\ov c\un d}-\tfrac{1}{2}G_{\un c}{}^{\ov c\un d\ov b\ov d}\big)+D_{\un c}D^{\ov a}F_{\un d\ov c\ov d}\big(-\tfrac{1}{4}G_{\un a}{}^{\ov b\un d\ov d\ov c}+\tfrac{1}{2}G^{\un d\ov b}{}_{\un a}{}^{\ov d\ov c}\big)+D_{\un d}D_{\ov c}F_{\un a}{}^{\ov a}{}_{\ov d}\big(G_{\un c}{}^{\ov b\ov d\ov c\un d}+G_{\un c}{}^{\ov c\un d\ov b\ov d}\big)+G^{\ov b}{}_{\ov c\ov d\un d}\big(-\tfrac{1}{2}D_{\un c}D_{\un a}D^{\ov d}F^{\un d\ov a\ov c}+D_{\un c}D^{\un d}D^{\ov d}F_{\un a}{}^{\ov a\ov c}\big)%
+G_{\ov c}{}^{\ov b}{}_{\un d}{}^{\ov a}{}_{\un e}\big(-\tfrac{1}{2}D_{\un c}D_{\un a}F^{\ov c\un d\un e}+D_{\un c}D^{\un d}F^{\ov c}{}_{\un a}{}^{\un e}\big)+G_{\un c}{}^{\ov a}{}_{\un d\ov c\ov d}\big(\tfrac{1}{4}D_{\un a}D^{\ov b}F^{\un d\ov c\ov d}-\tfrac{1}{2}D^{\un d}D^{\ov b}F_{\un a}{}^{\ov c\ov d}\big)\big]$\allowbreak\ 
$+D_{\un d}F_{\un e\ov a\ov b}\big[D_{\un c}F_{\un a}{}^{\ov a}{}_{\ov c}\big(\tfrac{1}{4}G_{\un b}{}^{\ov c\un d\ov b\un e}-\tfrac{1}{2}G_{\un b}{}^{\ov c\un e\ov b\un d}-\tfrac{1}{2}G^{\un d\ov c}{}_{\un b}{}^{\ov b\un e}+G^{\un e\ov c}{}_{\un b}{}^{\ov b\un d}\big)+D_{\un c}F_{\ov c\un a}{}^{\un e}\big(-2G^{\ov c\ov a}{}_{\un b}{}^{\ov b\un d}+G^{\ov c\ov a\un d\ov b}{}_{\un b}+\tfrac{1}{2}\tilde G^{\ov b\ov a}{}_{\un b}{}^{\ov c\un d}-\tfrac{1}{2}\tilde G^{\ov b\ov a\un d\ov c}{}_{\un b}\big)+G^{\ov a\un d}{}_{\ov c\un b}\big(-\tfrac{5}{4}D_{\un c}D_{\un a}F^{\un e\ov b\ov c}+2D_{\un c}D^{\un e}F_{\un a}{}^{\ov b\ov c}\big)+G^{\ov a\un e}{}_{\ov c\un b}\big(\tfrac{3}{4}D_{\un c}D_{\un a}F^{\un d\ov b\ov c}-\tfrac{1}{2}D_{\un c}D^{\un d}F_{\un a}{}^{\ov b\ov c}\big)+G^{\ov b}{}_{\un b\ov c}{}^{\un d}\big(-\tfrac{3}{4}D_{\un c}D_{\un a}F^{\un e\ov a\ov c}+D_{\un c}D^{\un e}F_{\un a}{}^{\ov a\ov c}\big)+G_{\un c}{}^{\ov a\un d}{}_{\ov c\un b}\big(-\tfrac{5}{4}D_{\un a}F^{\un e\ov b\ov c}+2D^{\un e}F_{\un a}{}^{\ov b\ov c}\big)+G_{\un c}{}^{\ov a\un e}{}_{\ov c\un b}\big(\tfrac{3}{4}D_{\un a}F^{\un d\ov b\ov c}-\tfrac{1}{2}D^{\un d}F_{\un a}{}^{\ov b\ov c}\big)+G_{\un c}{}^{\ov b}{}_{\un a\ov c}{}^{\un d}\big(-\tfrac{3}{4}D_{\un b}F^{\un e\ov a\ov c}+D^{\un e}F_{\un b}{}^{\ov a\ov c}\big)+G_{\un c\ov c\un a}{}^{\ov a\un d}\big(-\tfrac{5}{4}D_{\un b}F^{\un e\ov b\ov c}+2D^{\un e}F_{\un b}{}^{\ov b\ov c}\big)+G_{\un c\ov c\un a}{}^{\ov a\un e}\big(\tfrac{3}{4}D_{\un b}F^{\un d\ov b\ov c}-\tfrac{1}{2}D^{\un d}F_{\un b}{}^{\ov b\ov c}\big)+G_{\un c\ov c}{}^{\un d\ov b}{}_{\un b}\big(-\tfrac{3}{4}D_{\un a}F^{\un e\ov a\ov c}+D^{\un e}F_{\un a}{}^{\ov a\ov c}\big)+\tfrac{1}{2}D_{\un a}F^{\un d\ov a}{}_{\ov c}G_{\un c}{}^{\ov c\un e\ov b}{}_{\un b}+\tfrac{1}{2}D_{\un b}F^{\un d\ov a}{}_{\ov c}G_{\un c}{}^{\ov b}{}_{\un a}{}^{\ov c\un e}%
+\tfrac{1}{2}D_{\un c}F_{\ov c\un a}{}^{\un d}G^{\ov c\ov a}{}_{\un b}{}^{\ov b\un e}+\tfrac{1}{2}D_{\un c}D_{\un a}F^{\un d\ov a}{}_{\ov c}G^{\ov b}{}_{\un b}{}^{\ov c\un e}+\tfrac{1}{2}D_{\un c}D_{\ov c}F_{\un a}{}^{\ov a\ov b}G^{\ov c\un d}{}_{\un b}{}^{\un e}-\tfrac{1}{2}D_{\un c}D_{\ov c}F^{\un d\ov a\ov b}G^{\ov c}{}_{\un b\un a}{}^{\un e}\big]$\allowbreak\ 
$+D_{\ov a}F_{\un b\ov b\ov c}\big[G^{\ov b}{}_{\un d}{}^{\ov c}{}_{\un e}\big(\tfrac{1}{2}D_{\un c}D^{\ov a}F_{\un a}{}^{\un d\un e}+\tfrac{1}{2}D_{\un c}D_{\un a}F^{\ov a\un d\un e}+D_{\un c}D^{\un e}F^{\ov a}{}_{\un a}{}^{\un d}\big)+D_{\un a}F_{\un d}{}^{\ov a}{}_{\ov d}\big(-\tfrac{1}{4}G_{\un c}{}^{\ov c\ov b\ov d\un d}-\tfrac{1}{4}G_{\un c}{}^{\ov d\un d\ov c\ov b}\big)+D_{\un d}F_{\un a}{}^{\ov a}{}_{\ov d}\big(\tfrac{1}{2}G_{\un c}{}^{\ov c\ov b\ov d\un d}+\tfrac{1}{2}G_{\un c}{}^{\ov d\un d\ov c\ov b}\big)+D_{\un d}F_{\un a}{}^{\ov b}{}_{\ov d}\big(G_{\un c}{}^{\ov c\ov d\ov a\un d}+G_{\un c}{}^{\ov a\un d\ov c\ov d}\big)+D_{\un c}D^{\ov a}F_{\un d}{}^{\ov c}{}_{\ov d}\big(G^{\ov b}{}_{\un a}{}^{\ov d\un d}-2G^{\ov b\un d\ov d}{}_{\un a}\big)+D_{\un c}D_{\ov d}F_{\un d}{}^{\ov b\ov c}\big(-\tfrac{1}{4}G^{\ov a}{}_{\un a}{}^{\ov d\un d}+\tfrac{1}{2}G^{\ov a\un d\ov d}{}_{\un a}\big)+G^{\ov b\ov c}{}_{\ov d\un d}\big(\tfrac{1}{4}D_{\un c}D_{\un a}F^{\un d\ov a\ov d}-\tfrac{1}{2}D_{\un c}D^{\un d}F_{\un a}{}^{\ov a\ov d}\big)+G_{\un c}{}^{\ov b}{}_{\un d}{}^{\ov c}{}_{\un e}\big(D^{\ov a}F_{\un a}{}^{\un d\un e}+D^{\un e}F^{\ov a}{}_{\un a}{}^{\un d}\big)+2D_{\un c}F_{\un a\un d\un e}G^{\ov a\ov b\un d\ov c\un e}-\tfrac{1}{8}D_{\un c}D^{\ov a}F_{\un d}{}^{\ov b\ov c}G_{\un a}{}^{\un d}+D_{\un c}D_{\un d}F_{\un a}{}^{\ov b}{}_{\ov d}G^{\ov c\ov d\ov a\un d}+\tfrac{1}{2}D_{\un c}D_{\un d}F_{\un e}{}^{\ov b\ov c}G^{\ov a\un d}{}_{\un a}{}^{\un e}\big]$\allowbreak\ 
$+D_{\un c}D_{\ov a}F_{\un d\ov b\ov c}\big[F_{\un a}{}^{\un d}{}_{\un e}\big(2G^{\ov a\ov c}{}_{\un b}{}^{\ov b\un e}-G^{\ov a\ov c\un e\ov b}{}_{\un b}+\tfrac{1}{2}\tilde G^{\ov c\ov b}{}_{\un b}{}^{\ov a\un e}-\tfrac{1}{2}\tilde G^{\ov c\ov b\un e\ov a}{}_{\un b}\big)+F_{\un a}{}^{\ov b}{}_{\ov d}\big(\tfrac{1}{2}\tilde G^{\ov c\ov d}{}_{\un b}{}^{\ov a\un d}-\tilde G^{\ov c\ov d\un d\ov a}{}_{\un b}\big)+F_{\ov d\un a}{}^{\un d}\big(-G^{\ov a\ov c\ov b\ov d}{}_{\un b}-G^{\ov d\ov c\ov b\ov a}{}_{\un b}\big)+D_{\ov d}F_{\un a}{}^{\ov b\ov c}\big(\tfrac{1}{2}G^{\ov a}{}_{\un b}{}^{\ov d\un d}-\tfrac{1}{4}G^{\ov a\un d\ov d}{}_{\un b}\big)+G^{\ov b\ov c}{}_{\ov d\un b}\big(-\tfrac{1}{4}D_{\un a}F^{\un d\ov a\ov d}+\tfrac{1}{2}D^{\un d}F_{\un a}{}^{\ov a\ov d}\big)+G^{\ov c}{}_{\ov d}{}^{\ov a}{}_{\un b}\big(D_{\un a}F^{\un d\ov b\ov d}-2D^{\un d}F_{\un a}{}^{\ov b\ov d}\big)-\tfrac{1}{8}D^{\ov a}F_{\un a}{}^{\ov b\ov c}G_{\un b}{}^{\un d}+\tfrac{1}{4}D_{\un a}F_{\un e}{}^{\ov b\ov c}G^{\ov a}{}_{\un b}{}^{\un d\un e}\big]$\allowbreak\ 
$+F_{\ov a\un b\un d}\big[G_{\ov b}{}^{\un d}{}_{\ov c\un e}\big(\tfrac{1}{2}D_{\un c}D^{\ov a}D_{\un a}F^{\un e\ov b\ov c}-D_{\un c}D^{\ov a}D^{\un e}F_{\un a}{}^{\ov b\ov c}+\tfrac{1}{2}D_{\un c}D_{\un a}D^{\ov a}F^{\un e\ov b\ov c}-D_{\un c}D^{\un e}D^{\ov a}F_{\un a}{}^{\ov b\ov c}\big)+G_{\un c\ov b\un e\ov c}{}^{\un d}\big(-\tfrac{1}{2}D^{\ov a}D_{\un a}F^{\un e\ov b\ov c}+D^{\ov a}D^{\un e}F_{\un a}{}^{\ov b\ov c}-\tfrac{1}{2}D_{\un a}D^{\ov a}F^{\un e\ov b\ov c}+D^{\un e}D^{\ov a}F_{\un a}{}^{\ov b\ov c}\big)+G^{\ov a}{}_{\ov b\un e\ov c}{}^{\un d}\big(-D_{\un c}D_{\un a}F^{\un e\ov b\ov c}+2D_{\un c}D^{\un e}F_{\un a}{}^{\ov b\ov c}\big)+G_{\ov b\un e}{}^{\un d}\big(\tfrac{1}{4}D_{\un c}D_{\un a}F^{\un e\ov a\ov b}-\tfrac{1}{2}D_{\un c}D^{\un e}F_{\un a}{}^{\ov a\ov b}\big)+\tfrac{1}{2}D_{\un c}D^{\ov a}D_{\ov b}F_{\un a\ov c\ov d}G^{\ov c\ov d\ov b\un d}\big]$\allowbreak\ 
$+D_{\un a}F_{\un d\ov a\ov b}\big[D_{\un c}F_{\ov c}{}^{\un d}{}_{\un e}\big(\tfrac{1}{2}G^{\ov c\ov a\un e\ov b}{}_{\un b}+\tfrac{1}{4}\tilde G^{\ov b\ov a}{}_{\un b}{}^{\ov c\un e}-\tfrac{1}{4}\tilde G^{\ov b\ov a\un e\ov c}{}_{\un b}\big)+G^{\ov a}{}_{\un e\ov c\un b}\big(-\tfrac{1}{2}D_{\un c}D^{\un d}F^{\un e\ov b\ov c}+\tfrac{3}{4}D_{\un c}D^{\un e}F^{\un d\ov b\ov c}\big)+G^{\ov b}{}_{\un b\ov c\un e}\big(-\tfrac{3}{4}D_{\un c}D^{\un d}F^{\un e\ov a\ov c}+\tfrac{5}{4}D_{\un c}D^{\un e}F^{\un d\ov a\ov c}\big)+G_{\un c}{}^{\ov b\un d}{}_{\ov c\un e}\big(\tfrac{1}{2}D_{\un b}F^{\un e\ov a\ov c}-D^{\un e}F_{\un b}{}^{\ov a\ov c}\big)+G_{\un c}{}^{\un d}{}_{\un e}\big(\tfrac{1}{16}D_{\un b}F^{\un e\ov a\ov b}-\tfrac{1}{8}D^{\un e}F_{\un b}{}^{\ov a\ov b}\big)\big]$\allowbreak\ 
$+D_{\un d}F_{\un b\ov a\ov b}\big[G^{\ov a\un d}{}_{\ov c\un e}\big(D_{\un c}D_{\un a}F^{\un e\ov b\ov c}-2D_{\un c}D^{\un e}F_{\un a}{}^{\ov b\ov c}\big)+G^{\un d}{}_{\un e}\big(-\tfrac{1}{8}D_{\un c}D_{\un a}F^{\un e\ov a\ov b}+\tfrac{1}{4}D_{\un c}D^{\un e}F_{\un a}{}^{\ov a\ov b}\big)+\tfrac{1}{4}D_{\un e}F_{\un a}{}^{\ov a\ov b}G_{\un c}{}^{\un e\un d}-2D_{\un e}F_{\un a}{}^{\ov b}{}_{\ov c}G_{\un c}{}^{\ov c\un e\ov a\un d}-\tfrac{1}{2}D_{\un c}D^{\ov a}F_{\un a\ov c\ov d}G^{\ov c\ov d\ov b\un d}+D_{\un c}D_{\ov c}F_{\un a}{}^{\ov b}{}_{\ov d}G^{\ov a\ov d\ov c\un d}\big]$\allowbreak\ 
$+D_{\un b}F_{\un d\ov a\ov b}\big[G^{\ov a\un d}{}_{\ov c\un e}\big(-\tfrac{1}{2}D_{\un c}D_{\un a}F^{\un e\ov b\ov c}+D_{\un c}D^{\un e}F_{\un a}{}^{\ov b\ov c}\big)+G^{\un d}{}_{\un e}\big(\tfrac{1}{16}D_{\un c}D_{\un a}F^{\un e\ov a\ov b}-\tfrac{1}{8}D_{\un c}D^{\un e}F_{\un a}{}^{\ov a\ov b}\big)-\tfrac{1}{8}D_{\un e}F_{\un a}{}^{\ov a\ov b}G_{\un c}{}^{\un e\un d}+D_{\un e}F_{\un a}{}^{\ov b}{}_{\ov c}G_{\un c}{}^{\ov c\un e\ov a\un d}+\tfrac{1}{4}D_{\un c}D^{\ov a}F_{\un a\ov c\ov d}G^{\ov c\ov d\ov b\un d}\big]$\allowbreak\ 
$+D_{\un c}D_{\un d}F_{\un e\ov a\ov b}\big[F_{\ov c\un a}{}^{\un e}\big(-2G^{\ov c\ov a}{}_{\un b}{}^{\ov b\un d}+G^{\ov c\ov a\un d\ov b}{}_{\un b}\big)+\tfrac{1}{2}F_{\ov c\un a}{}^{\un d}G^{\ov c\ov a}{}_{\un b}{}^{\ov b\un e}-\tfrac{1}{2}D^{\un d}F_{\un a}{}^{\ov b}{}_{\ov c}G^{\ov a\un e\ov c}{}_{\un b}+D^{\un e}F_{\un a}{}^{\ov a}{}_{\ov c}G^{\ov b}{}_{\un b}{}^{\ov c\un d}+2D^{\un e}F_{\un a}{}^{\ov b}{}_{\ov c}G^{\ov a\un d\ov c}{}_{\un b}\big]$\allowbreak\ 
$+F_{\ov a\un d\un e}\big[D_{\un c}D_{\un a}F^{\un d}{}_{\ov b\ov c}\big(\tfrac{1}{2}G^{\ov a\ov b\un e\ov c}{}_{\un b}+\tfrac{1}{4}\tilde G^{\ov c\ov b}{}_{\un b}{}^{\ov a\un e}\big)+G_{\un c\ov b\un a\ov c}{}^{\un d}\big(-\tfrac{1}{2}D_{\un b}D^{\ov a}F^{\un e\ov b\ov c}+D^{\un e}D^{\ov a}F_{\un b}{}^{\ov b\ov c}\big)\big]$\allowbreak\ 
$+D_{\ov a}F_{\ov b\un b\un d}\big[\tfrac{1}{2}D^{\ov a}F^{\ov b}{}_{\un a\un e}G_{\un c}{}^{\un e\un d}+\tfrac{1}{2}D_{\un c}F^{\ov a}{}_{\un a\un e}G^{\ov b\un e\un d}+\tfrac{1}{2}D_{\un c}F^{\ov b}{}_{\un a\un e}G^{\ov a\un e\un d}+\tfrac{1}{2}D_{\un c}D^{\ov a}F^{\ov b}{}_{\un a\un e}G^{\un d\un e}\big]$\allowbreak\ 
$+D_{\un c}D_{\ov a}F_{\un a\ov b\ov c}\big[F_{\un b\un d\un e}\big(2G^{\ov a\ov b\un d\ov c\un e}+\tfrac{1}{2}\tilde G^{\ov c\ov b\un e\ov a\un d}\big)+\tfrac{1}{2}D^{\ov a}F_{\un b\un d\un e}G^{\ov b\un d\ov c\un e}\big]$\allowbreak\ 
$+D_{\ov a}D_{\ov b}F_{\un b\ov c\ov d}\big[F^{\ov a}{}_{\un a\un d}\big(-\tfrac{1}{2}G_{\un c}{}^{\ov d\ov c\ov b\un d}-\tfrac{1}{2}G_{\un c}{}^{\ov b\un d\ov d\ov c}\big)+\tfrac{1}{2}D_{\un c}F^{\ov a}{}_{\un a\un d}G^{\ov c\ov d\ov b\un d}\big]$\allowbreak\ 
$+D_{\un c}F_{\un a\ov a\ov b}G_{\ov c\ov d}{}^{\ov a}{}_{\un d}\big(\tfrac{1}{4}D_{\un b}D^{\ov b}F^{\un d\ov c\ov d}-\tfrac{1}{2}D^{\un d}D^{\ov b}F_{\un b}{}^{\ov c\ov d}\big)$
\end{flushleft}

\medskip\noindent\textit{Terms with 5 fluxes and 2 derivatives (527 terms).}\nopagebreak
\begin{flushleft}\scriptsize
$F_{\un d\ov a\ov b}\big[F_{\ov c\un b\un e}\big(D^{\un e}F^{\un d\ov a}{}_{\ov d}\{-\tfrac{1}{2}G_{\un c}{}^{\ov b\ov d\ov c}{}_{\un a}-\tfrac{1}{2}G_{\un c}{}^{\ov c}{}_{\un a}{}^{\ov b\ov d}\}+D^{\ov c}F_{\un a}{}^{\un d}{}_{\un f}G_{\un c}{}^{\ov b\un f\ov a\un e}+\tfrac{3}{2}D^{\ov c}F^{\un d\ov a}{}_{\ov d}G_{\un c}{}^{\ov b}{}_{\un a}{}^{\ov d\un e}-\tfrac{3}{2}D^{\ov c}F^{\un d\ov b}{}_{\ov d}G_{\un c}{}^{\ov d}{}_{\un a}{}^{\ov a\un e}+D_{\un c}F_{\un a}{}^{\ov c}{}_{\ov d}G^{\ov d\ov b\un d\ov a\un e}+2D_{\un c}F_{\un a}{}^{\un d}{}_{\un f}G^{\ov c\ov b\un f\ov a\un e}+D_{\un c}F^{\un d\ov a}{}_{\ov d}G^{\ov c\ov b}{}_{\un a}{}^{\ov d\un e}-D_{\un c}F^{\un d\ov b}{}_{\ov d}G^{\ov c\ov d}{}_{\un a}{}^{\ov a\un e}-D_{\un c}F^{\un d\ov c}{}_{\ov d}G^{\ov d\ov b}{}_{\un a}{}^{\ov a\un e}+2D_{\un c}D^{\ov c}F_{\un a}{}^{\ov a}{}_{\ov d}G^{\ov b\un d\ov d\un e}+2D_{\un c}D^{\ov c}F_{\un a}{}^{\ov b}{}_{\ov d}G^{\ov a\un e\ov d\un d}+\tfrac{1}{2}D_{\un c}D^{\ov c}F_{\un a}{}^{\un d}{}_{\un f}G^{\ov a\un e\ov b\un f}+D_{\un c}D^{\ov c}F^{\un d\ov a}{}_{\ov d}G^{\ov b}{}_{\un a}{}^{\ov d\un e}-D_{\un c}D^{\ov c}F^{\un d\ov b}{}_{\ov d}G^{\ov a\un e\ov d}{}_{\un a}\big)+F_{\un b\ov c\ov d}\big(G^{\ov a\un d\ov d}{}_{\un e}\{\tfrac{1}{2}D_{\un c}D_{\un a}F^{\un e\ov b\ov c}-D_{\un c}D^{\un e}F_{\un a}{}^{\ov b\ov c}\}+G^{\ov a}{}_{\un e}{}^{\ov d}{}_{\un a}\{-\tfrac{1}{2}D_{\un c}D^{\un d}F^{\un e\ov b\ov c}+\tfrac{1}{4}D_{\un c}D^{\un e}F^{\un d\ov b\ov c}\}+G^{\ov b}{}_{\un e}{}^{\ov c\un d}\{-D_{\un c}D_{\un a}F^{\un e\ov a\ov d}+D_{\un c}D^{\un e}F_{\un a}{}^{\ov a\ov d}\}-\tfrac{1}{2}D_{\un c}D^{\ov d}F_{\un e}{}^{\ov a\ov b}G^{\ov c\un e}{}_{\un a}{}^{\un d}-D_{\un c}D_{\un e}F^{\un d\ov a\ov d}G^{\ov b}{}_{\un a}{}^{\ov c\un e}-\tfrac{1}{2}D_{\un c}D_{\ov e}F^{\un d\ov a\ov d}G^{\ov b\ov c\ov e}{}_{\un a}\big)%
+G_{\un c\ov c\un a}{}^{\ov b}{}_{\un e}\big(\tfrac{1}{2}F_{\un b}{}^{\un e}{}_{\un f}D^{\un f}F^{\un d\ov a\ov c}+G^{\un d\ov c\ov a}{}_{\un b}{}^{\un e}-G_{\un b}{}^{\ov c\un d\ov a\un e}+\tfrac{1}{2}G_{\un b}{}^{\ov c\un e\ov a\un d}+G^{\un d\ov c}{}_{\un b}{}^{\ov a\un e}-G^{\un d\ov c\un e\ov a}{}_{\un b}-G^{\un e\ov c}{}_{\un b}{}^{\ov a\un d}+G^{\un e\ov c\un d\ov a}{}_{\un b}\big)+F_{\un e\ov c\ov d}\big(D_{\un c}D^{\ov b}F_{\un a}{}^{\ov c\ov d}\{-G^{\ov a}{}_{\un b}{}^{\un d\un e}+\tfrac{1}{2}\tilde G^{\ov a\un e}{}_{\un b}{}^{\un d}\}+G_{\un c}{}^{\ov d}{}_{\un a}{}^{\ov a}{}_{\un b}\{-2D^{\un d}F^{\un e\ov b\ov c}+2D^{\un e}F^{\un d\ov b\ov c}\}-\tfrac{1}{2}D_{\un c}D^{\ov a}F_{\un a}{}^{\ov c\ov d}G^{\ov b\un d}{}_{\un b}{}^{\un e}-\tfrac{1}{4}D_{\un c}D^{\ov a}F^{\un d\ov c\ov d}G^{\ov b}{}_{\un a\un b}{}^{\un e}+\tfrac{1}{4}D_{\un c}D^{\ov b}F^{\un d\ov c\ov d}G^{\ov a}{}_{\un b\un a}{}^{\un e}\big)+D_{\un c}F^{\un d\ov a}{}_{\ov c}\big(D_{\un a}F_{\un e}{}^{\ov c}{}_{\ov d}\{\tfrac{1}{4}G^{\ov b}{}_{\un b}{}^{\ov d\un e}-\tfrac{1}{2}G^{\ov b\un e\ov d}{}_{\un b}\}+D_{\un e}F_{\un a}{}^{\ov c}{}_{\ov d}\{-G^{\ov b}{}_{\un b}{}^{\ov d\un e}+G^{\ov b\un e\ov d}{}_{\un b}\}+G^{\ov b}{}_{\un a\ov d\un e}\{\tfrac{1}{2}D_{\un b}F^{\un e\ov c\ov d}-D^{\un e}F_{\un b}{}^{\ov c\ov d}\}+D_{\ov d}F_{\un b}{}^{\ov c}{}_{\ov e}G^{\ov b\ov e\ov d}{}_{\un a}\big)+G_{\un c}{}^{\ov b}{}_{\un a\ov c\un e}\big(-2G^{\un e\ov c\ov a}{}_{\un b}{}^{\un d}-\tfrac{3}{4}G_{\un b}{}^{\ov c\un e\ov a\un d}+G^{\un d\ov c}{}_{\un b}{}^{\ov a\un e}-G^{\un e\ov a\un d\ov c}{}_{\un b}+2G^{\un e\ov c}{}_{\un b}{}^{\ov a\un d}-3G^{\un e\ov c\un d\ov a}{}_{\un b}\big)+D_{\un c}F^{\un d}{}_{\ov c\ov d}\big(G^{\ov a}{}_{\un b}{}^{\ov b}{}_{\un e}\{\tfrac{1}{16}D_{\un a}F^{\un e\ov c\ov d}-\tfrac{1}{4}D^{\un e}F_{\un a}{}^{\ov c\ov d}\}%
+G^{\ov a}{}_{\un e}{}^{\ov b}{}_{\un a}\{-\tfrac{1}{8}D_{\un b}F^{\un e\ov c\ov d}+\tfrac{1}{4}D^{\un e}F_{\un b}{}^{\ov c\ov d}\}+\tfrac{1}{8}D_{\ov e}F_{\un b}{}^{\ov c\ov d}G^{\ov a\ov b\ov e}{}_{\un a}\big)+G_{\un c\ov c\un a}{}^{\ov b}{}_{\ov d}\big(2G^{\ov c\ov a}{}_{\un b}{}^{\ov d\un d}-2\tilde G^{\ov d\ov a}{}_{\un b}{}^{\ov c\un d}+\tilde G^{\ov d\ov a\un d\ov c}{}_{\un b}-2G^{\un d\ov d\ov a\ov c}{}_{\un b}+\tfrac{1}{2}G_{\un b}{}^{\ov c\un d\ov d\ov a}\big)+F_{\un b}{}^{\un d}{}_{\un e}\big(G^{\ov a\un e}{}_{\ov c\un f}\{-D_{\un c}D_{\un a}F^{\un f\ov b\ov c}+2D_{\un c}D^{\un f}F_{\un a}{}^{\ov b\ov c}\}+G^{\un e}{}_{\un f}\{\tfrac{1}{8}D_{\un c}D_{\un a}F^{\un f\ov a\ov b}-\tfrac{1}{4}D_{\un c}D^{\un f}F_{\un a}{}^{\ov a\ov b}\}\big)+F_{\ov c\un a\un e}\big(D^{\ov c}F_{\ov d\un b}{}^{\un d}\{\tfrac{1}{2}G_{\un c}{}^{\ov b\ov a\ov d\un e}+\tfrac{1}{2}G_{\un c}{}^{\ov d\un e\ov b\ov a}\}+D_{\un c}D_{\un f}F^{\un e\ov a\ov b}\{\tfrac{1}{2}G^{\ov c}{}_{\un b}{}^{\un d\un f}+\tfrac{1}{2}G^{\ov c\un f}{}_{\un b}{}^{\un d}\}\big)+D_{\un c}F_{\un e\ov c\ov d}\big(G^{\ov b}{}_{\un b}{}^{\ov c}{}_{\un a}\{-\tfrac{5}{4}D^{\un d}F^{\un e\ov a\ov d}+\tfrac{3}{4}D^{\un e}F^{\un d\ov a\ov d}\}+G^{\ov b\un e\ov c}{}_{\un a}\{-D_{\un b}F^{\un d\ov a\ov d}+2D^{\un d}F_{\un b}{}^{\ov a\ov d}\}\big)+G^{\ov b}{}_{\un b\ov c\un e}\big(F_{\un a}{}^{\un d}{}_{\un f}\{2D_{\un c}D^{\un e}F^{\un f\ov a\ov c}-\tfrac{1}{2}D_{\un c}D^{\un f}F^{\un e\ov a\ov c}\}+D_{\un c}F_{\un a}{}^{\un e}{}_{\un f}\{2D^{\un d}F^{\un f\ov a\ov c}-\tfrac{1}{2}D^{\un f}F^{\un d\ov a\ov c}\}\big)+G_{\un c\ov c}{}^{\ov a}{}_{\un a\un e}\big(-G_{\un b}{}^{\ov b\un d\ov c\un e}+2G^{\un d\ov b}{}_{\un b}{}^{\ov c\un e}-G^{\un d\ov b\un e\ov c}{}_{\un b}+\tfrac{1}{2}G^{\un e\ov b\un d\ov c}{}_{\un b}\big)+F^{\un d}{}_{\ov c\ov d}\big(G^{\ov a}{}_{\un b}{}^{\ov b}{}_{\un e}\{\tfrac{3}{16}D_{\un c}D_{\un a}F^{\un e\ov c\ov d}%
-\tfrac{1}{2}D_{\un c}D^{\un e}F_{\un a}{}^{\ov c\ov d}\}+\tfrac{1}{4}D_{\un c}D_{\ov e}F_{\un a}{}^{\ov a\ov b}G^{\ov c\ov d\ov e}{}_{\un b}\big)+G_{\un c}{}^{\ov b}{}_{\ov c\ov d\un a}\big(2G^{\ov d\ov a}{}_{\un b}{}^{\ov c\un d}-2G^{\un d\ov c\ov a\ov d}{}_{\un b}+\tfrac{1}{2}G_{\un b}{}^{\ov d\un d\ov c\ov a}\big)+G_{\un c\ov c}{}^{\ov a}{}_{\ov d\un a}\big(-\tfrac{3}{2}G^{\ov d\ov b\un d\ov c}{}_{\un b}-2G^{\ov d\ov c}{}_{\un b}{}^{\ov b\un d}+G^{\un d\ov d}{}_{\un b}{}^{\ov b\ov c}\big)+G_{\un c}{}^{\ov b}{}_{\un a\ov c\ov d}\big(\tfrac{1}{4}G_{\un b}{}^{\ov d\ov c\ov a\un d}+\tfrac{1}{4}G_{\un b}{}^{\ov a\un d\ov d\ov c}-\tfrac{1}{2}G^{\un d\ov a}{}_{\un b}{}^{\ov d\ov c}\big)+G_{\un c\ov c\un a\ov d}{}^{\ov a}\big(-\tfrac{3}{2}G^{\ov c\ov b\un d\ov d}{}_{\un b}-2G^{\ov c\ov d}{}_{\un b}{}^{\ov b\un d}+G^{\un d\ov c}{}_{\un b}{}^{\ov b\ov d}\big)+G_{\un c\ov c\un a}{}^{\ov a}{}_{\un e}\big(G_{\un b}{}^{\ov b\ov c\un d\un e}+G^{\un e\ov b\ov c}{}_{\un b}{}^{\un d}+G^{\un d\ov b\un e\ov c}{}_{\un b}\big)+F_{\un a\un e\un f}D_{\un c}D_{\ov c}F^{\un e\ov a\ov b}\{\tfrac{1}{2}G^{\ov c}{}_{\un b}{}^{\un d\un f}+\tfrac{1}{2}G^{\ov c\un f}{}_{\un b}{}^{\un d}\}+F^{\un d\ov b}{}_{\ov c}G^{\ov a}{}_{\un b\ov d\un e}\{-\tfrac{3}{4}D_{\un c}D_{\un a}F^{\un e\ov c\ov d}+2D_{\un c}D^{\un e}F_{\un a}{}^{\ov c\ov d}\}+F_{\ov c\un e\un f}D_{\un c}D_{\un a}F^{\un e\ov a\ov b}\{\tfrac{1}{4}G^{\ov c}{}_{\un b}{}^{\un d\un f}+\tfrac{1}{4}G^{\ov c\un f}{}_{\un b}{}^{\un d}\}+G_{\ov c\un b}{}^{\un d}\big(-\tfrac{1}{4}G_{\un c}{}^{\ov b\ov a\ov c}{}_{\un a}-\tfrac{1}{4}G_{\un c}{}^{\ov c}{}_{\un a}{}^{\ov b\ov a}\big)+G_{\un c}{}^{\ov b\ov a}{}_{\un a\un e}\big(-\tfrac{1}{8}G_{\un b}{}^{\un d\un e}+\tfrac{1}{4}G^{\un d}{}_{\un b}{}^{\un e}\big)+G_{\un c}{}^{\ov b}{}_{\ov c\un e}{}^{\un d}\big(-G_{\un a}{}^{\ov c\un e\ov a}{}_{\un b}%
+G^{\un e\ov c}{}_{\un a}{}^{\ov a}{}_{\un b}\big)+G_{\un c}{}^{\ov a}{}_{\un a\ov c\ov d}\big(G^{\ov b\ov c\un d\ov d}{}_{\un b}+\tfrac{1}{2}\tilde G^{\ov d\ov c}{}_{\un b}{}^{\ov b\un d}\big)+G_{\un c\ov c}{}^{\un d}{}_{\ov d}{}^{\ov a}\big(-\tfrac{1}{2}\tilde G^{\ov b\ov d}{}_{\un a}{}^{\ov c}{}_{\un b}-\tfrac{1}{2}\tilde G^{\ov b\ov d}{}_{\un b}{}^{\ov c}{}_{\un a}\big)+G_{\un c}{}^{\ov b}{}_{\un a}{}^{\ov a}{}_{\un e}\big(\tfrac{3}{16}G_{\un b}{}^{\un d\un e}+\tfrac{1}{2}G^{\un e}{}_{\un b}{}^{\un d}\big)+G_{\un c}{}^{\ov b}{}_{\un e}{}^{\ov a}{}_{\un b}\big(\tfrac{3}{16}G_{\un a}{}^{\un e\un d}-\tfrac{1}{2}G^{\un e}{}_{\un a}{}^{\un d}\big)+G_{\un c}{}^{\ov b}{}_{\un e\ov c}{}^{\un d}\big(-G_{\un a}{}^{\ov a\un e\ov c}{}_{\un b}+G^{\un e\ov a}{}_{\un a}{}^{\ov c}{}_{\un b}\big)+G_{\un c\ov c\un e}{}^{\ov a}{}_{\un b}\big(\tfrac{3}{4}G_{\un a}{}^{\ov c\un e\ov b\un d}-2G^{\un e\ov c}{}_{\un a}{}^{\ov b\un d}\big)+G_{\un c\ov c\un e}{}^{\ov b\un d}\big(-\tfrac{5}{4}G_{\un a}{}^{\ov c\un e\ov a}{}_{\un b}+2G^{\un e\ov c}{}_{\un a}{}^{\ov a}{}_{\un b}\big)+F^{\ov b\un d}{}_{\un e}D_{\un c}D^{\ov a}F_{\un a\ov c\ov d}G^{\ov c\un e\ov d}{}_{\un b}+2F_{\un a}{}^{\un d}{}_{\un e}D_{\un c}D_{\ov c}F^{\un e\ov b}{}_{\ov d}G^{\ov a\ov d\ov c}{}_{\un b}-\tfrac{1}{2}D_{\un c}F_{\ov c\un a\un e}D^{\ov c}F_{\ov d\un b}{}^{\un d}G^{\ov a\ov b\ov d\un e}+\tfrac{1}{2}G_{\ov c}{}^{\ov b\ov a}{}_{\ov d}{}^{\un d}G_{\un c}{}^{\ov c}{}_{\un a}{}^{\ov d}{}_{\un b}-2G_{\un e\ov c}{}^{\ov a}{}_{\un a}{}^{\un d}G_{\un c}{}^{\ov c\un e\ov b}{}_{\un b}-\tfrac{3}{16}G_{\un a}{}^{\ov b}{}_{\un e}{}^{\ov a}{}_{\un b}G_{\un c}{}^{\un d\un e}\big]$\allowbreak\ 
$+D_{\un c}F_{\un d\ov a\ov b}\big[G_{\ov c\un e\un a}{}^{\un d}\big(-\tfrac{1}{2}F_{\un b}{}^{\un e}{}_{\un f}D^{\ov c}F^{\un f\ov a\ov b}-\tfrac{1}{2}\tilde G^{\ov b\ov a}{}_{\un b}{}^{\ov c\un e}+\tfrac{1}{4}G_{\un b}{}^{\ov b\ov a\ov c\un e}-\tfrac{1}{2}G^{\un e\ov b\ov a\ov c}{}_{\un b}+\tfrac{1}{4}G_{\un b}{}^{\ov c\un e\ov b\ov a}-\tfrac{1}{2}G^{\un e\ov c}{}_{\un b}{}^{\ov b\ov a}\big)+G_{\ov c\un b}{}^{\un d}{}_{\un e}\big(G^{\ov c\ov a}{}_{\un a}{}^{\ov b\un e}+\tfrac{1}{4}G_{\un a}{}^{\ov b\ov a\ov c\un e}-\tfrac{1}{2}G^{\un e\ov b\ov a\ov c}{}_{\un a}+\tfrac{1}{4}G_{\un a}{}^{\ov c\un e\ov b\ov a}-\tfrac{1}{2}G^{\un e\ov c}{}_{\un a}{}^{\ov b\ov a}\big)+F_{\ov c\un b\un e}\big(\tfrac{1}{8}D^{\ov c}F_{\un a}{}^{\ov a\ov b}G^{\un d\un e}+D^{\ov c}F^{\un d\ov a}{}_{\ov d}G^{\ov b}{}_{\un a}{}^{\ov d\un e}-D^{\ov c}F^{\un d\ov b}{}_{\ov d}G^{\ov a\un e\ov d}{}_{\un a}-D_{\un f}F^{\ov c}{}_{\un a}{}^{\un d}G^{\ov a\un f\ov b\un e}\big)+G_{\ov c\ov d}{}^{\ov b}{}_{\un b}\big(\tfrac{1}{4}G_{\un a}{}^{\ov d\ov c\ov a\un d}-\tfrac{1}{2}G^{\un d\ov d\ov c\ov a}{}_{\un a}+\tfrac{1}{4}G_{\un a}{}^{\ov a\un d\ov d\ov c}-\tfrac{1}{2}G^{\un d\ov a}{}_{\un a}{}^{\ov d\ov c}\big)+G_{\ov c\ov d}{}^{\ov b}{}_{\un a}\big(-G^{\ov a\ov d}{}_{\un b}{}^{\ov c\un d}+\tfrac{1}{2}G^{\ov a\ov d\un d\ov c}{}_{\un b}-\tfrac{1}{4}\tilde G^{\ov d\ov c}{}_{\un b}{}^{\ov a\un d}\big)+G^{\ov a}{}_{\un e\ov c\un b}\big(-\tfrac{1}{2}G_{\un a}{}^{\ov c\un e\ov b\un d}-G^{\un e\ov b}{}_{\un a}{}^{\ov c\un d}+G^{\un e\ov c}{}_{\un a}{}^{\ov b\un d}\big)+G^{\un d}{}_{\un e}\big(-\tfrac{3}{16}G_{\un a}{}^{\ov b\un e\ov a}{}_{\un b}+\tfrac{1}{8}G_{\un b}{}^{\ov a\un e\ov b}{}_{\un a}-\tfrac{1}{4}G^{\un e\ov a}{}_{\un b}{}^{\ov b}{}_{\un a}\big)+G^{\ov b}{}_{\ov c\ov d\un a}\big(2G^{\ov d\ov a}{}_{\un b}{}^{\ov c\un d}%
-G^{\ov d\ov c}{}_{\un b}{}^{\ov a\un d}\big)+G^{\ov a}{}_{\un a\ov c\un e}\big(-G^{\un d\ov b\un e\ov c}{}_{\un b}+G^{\un e\ov b\un d\ov c}{}_{\un b}\big)+G^{\ov a}{}_{\un b}{}^{\ov b}{}_{\un e}\big(\tfrac{1}{16}G_{\un a}{}^{\un e\un d}-\tfrac{1}{4}G^{\un e}{}_{\un a}{}^{\un d}\big)+G^{\ov a}{}_{\un b\ov c\un e}\big(G^{\un e\ov b}{}_{\un a}{}^{\ov c\un d}+2G^{\un e\ov c\un d\ov b}{}_{\un a}\big)+G^{\ov a}{}_{\un e}{}^{\ov b}{}_{\un a}\big(-\tfrac{1}{8}G_{\un b}{}^{\un e\un d}+\tfrac{1}{4}G^{\un e}{}_{\un b}{}^{\un d}\big)+G^{\ov a}{}_{\un e\ov c}{}^{\un d}\big(G_{\un a}{}^{\ov b\un e\ov c}{}_{\un b}-G^{\un e\ov b}{}_{\un a}{}^{\ov c}{}_{\un b}\big)+G^{\ov b}{}_{\un a\ov c\un e}\big(-\tfrac{1}{2}G_{\un b}{}^{\ov c\un e\ov a\un d}+G^{\un e\ov c}{}_{\un b}{}^{\ov a\un d}\big)+G^{\ov b}{}_{\un b\ov c\un e}\big(-\tfrac{1}{4}G_{\un a}{}^{\ov c\un e\ov a\un d}+G^{\un e\ov c}{}_{\un a}{}^{\ov a\un d}\big)+G_{\ov c\un a\ov d\un e}\big(\tfrac{1}{2}F^{\ov a}{}_{\un b}{}^{\un e}D^{\ov b}F^{\un d\ov c\ov d}-\tfrac{1}{2}F^{\ov b\un d\un e}D^{\ov a}F_{\un b}{}^{\ov c\ov d}\big)+G^{\ov a}{}_{\un b\un e}\big(\tfrac{1}{2}G^{\ov b}{}_{\un a}{}^{\un d\un e}-\tfrac{1}{4}G^{\ov b\un d}{}_{\un a}{}^{\un e}\big)+G^{\ov b}{}_{\un a\un e}\big(-\tfrac{1}{2}G^{\ov a}{}_{\un b}{}^{\un d\un e}+\tfrac{1}{4}G^{\ov a\un d}{}_{\un b}{}^{\un e}\big)+G_{\ov c\un a}{}^{\un d}{}_{\un e}\big(G^{\ov c\ov a}{}_{\un b}{}^{\ov b\un e}-G^{\ov c\ov a\un e\ov b}{}_{\un b}\big)+\tilde G_{\ov c}{}^{\un d}{}_{\un a\un e}\big(-\tfrac{1}{2}\tilde G^{\ov b\ov a}{}_{\un b}{}^{\ov c\un e}+\tfrac{1}{2}\tilde G^{\ov b\ov a\un e\ov c}{}_{\un b}\big)+G_{\un b\un e}\big(-\tfrac{1}{4}G^{\un d\ov a\un e\ov b}{}_{\un a}+\tfrac{1}{8}G^{\un e\ov a\un d\ov b}{}_{\un a}\big)+\tfrac{1}{2}F^{\ov a\un d}{}_{\un e}F_{\un b\ov c\ov d}G^{\ov b\ov d}{}_{\un a}{}^{\ov c\un e}%
+\tfrac{1}{4}G_{\ov c}{}^{\ov b\ov a}{}_{\ov d}{}^{\un d}G^{\ov c}{}_{\un b}{}^{\ov d}{}_{\un a}+\tfrac{1}{8}G^{\ov a\ov b}{}_{\ov c\un a}G^{\ov c}{}_{\un b}{}^{\un d}+\tfrac{1}{2}G^{\ov a}{}_{\ov c\ov d\un a}G^{\ov d\ov b\un d\ov c}{}_{\un b}-2G^{\ov a}{}_{\ov c\ov d\un b}G^{\ov d\ov b}{}_{\un a}{}^{\ov c\un d}+\tfrac{1}{4}G_{\ov c\ov d}{}^{\ov a}{}_{\un b}\tilde G^{\ov d\ov c}{}_{\un a}{}^{\ov b\un d}-G_{\ov c}{}^{\ov a}{}_{\un a}{}^{\ov b}{}_{\un e}G^{\ov c\un d}{}_{\un b}{}^{\un e}+\tfrac{1}{2}G_{\ov c}{}^{\ov a\un d\ov b}{}_{\un e}G^{\ov c}{}_{\un a\un b}{}^{\un e}-G^{\ov b}{}_{\un e\ov c\un a}G^{\un d\ov c\un e\ov a}{}_{\un b}-\tfrac{1}{4}G^{\ov a\un d}{}_{\un e}G^{\ov b}{}_{\un a\un b}{}^{\un e}+\tfrac{1}{4}G^{\ov b\un d}{}_{\un e}G^{\ov a}{}_{\un b\un a}{}^{\un e}\big]$\allowbreak\ 
$+G_{\ov a\un d\ov b\un e}\big[F_{\ov c\un b}{}^{\un e}\big(F^{\ov c}{}_{\un a\un f}\{-2D_{\un c}D^{\un d}F^{\un f\ov a\ov b}+\tfrac{1}{2}D_{\un c}D^{\un f}F^{\un d\ov a\ov b}\}+D_{\un c}F^{\ov c}{}_{\un a\un f}\{-2D^{\un d}F^{\un f\ov a\ov b}+\tfrac{1}{2}D^{\un f}F^{\un d\ov a\ov b}\}\big)+D_{\un c}F_{\un a}{}^{\un d}{}_{\un f}\big(-G_{\un b}{}^{\ov b\un e\ov a\un f}+2G^{\un e\ov b}{}_{\un b}{}^{\ov a\un f}-G^{\un e\ov b\un f\ov a}{}_{\un b}+\tfrac{1}{2}G^{\un f\ov b\un e\ov a}{}_{\un b}\big)+D_{\un c}D_{\ov c}F_{\un a}{}^{\ov a\ov b}\big(-G^{\ov c}{}_{\un b}{}^{\un d\un e}-2G^{\ov c\un e}{}_{\un b}{}^{\un d}-\tfrac{1}{2}\tilde G^{\ov c}{}_{\un b}{}^{\un d\un e}-\tilde G^{\ov c\un d}{}_{\un b}{}^{\un e}\big)+F_{\un a}{}^{\un e}{}_{\un f}\big(F_{\un b}{}^{\ov b}{}_{\ov c}\{-D_{\un c}D^{\un d}F^{\un f\ov a\ov c}+\tfrac{1}{2}D_{\un c}D^{\un f}F^{\un d\ov a\ov c}\}-F_{\un b}{}^{\ov a}{}_{\ov c}D_{\un c}D^{\un d}F^{\un f\ov b\ov c}\big)+F^{\un d\un e}{}_{\un f}\big(F_{\un b}{}^{\ov a}{}_{\ov c}D_{\un c}D_{\un a}F^{\un f\ov b\ov c}+F_{\un b}{}^{\ov b}{}_{\ov c}D_{\un c}D^{\un f}F_{\un a}{}^{\ov a\ov c}-\tfrac{1}{2}D_{\un c}F_{\ov c\un a}{}^{\un f}D^{\ov c}F_{\un b}{}^{\ov a\ov b}\big)+D_{\un c}F^{\un d\un e}{}_{\un f}\big(-\tfrac{1}{2}F_{\ov c\un a}{}^{\un f}D^{\ov c}F_{\un b}{}^{\ov a\ov b}-G_{\un a}{}^{\ov a\un f\ov b}{}_{\un b}+G^{\un f\ov a}{}_{\un a}{}^{\ov b}{}_{\un b}\big)+D_{\un a}F^{\un d\ov a}{}_{\ov c}\big(-\tfrac{3}{4}G_{\un c}{}^{\ov b\un e\ov c}{}_{\un b}+\tfrac{1}{2}G_{\un c}{}^{\ov c\un e\ov b}{}_{\un b}\big)+D_{\un b}F^{\un d\ov a}{}_{\ov c}\big(\tfrac{3}{2}G_{\un c}{}^{\ov b}{}_{\un a}{}^{\ov c\un e}-\tfrac{5}{4}G_{\un c}{}^{\ov c}{}_{\un a}{}^{\ov b\un e}\big)+D_{\un b}F^{\un e\ov b}{}_{\ov c}\big(G_{\un c}{}^{\ov c\ov a}{}_{\un a}{}^{\un d}-\tfrac{1}{2}G_{\un c}{}^{\ov a\un d\ov c}{}_{\un a}\big)%
+D^{\un d}F_{\un a}{}^{\ov a}{}_{\ov c}\big(G_{\un c}{}^{\ov b\un e\ov c}{}_{\un b}-G_{\un c}{}^{\ov c\un e\ov b}{}_{\un b}\big)+D^{\un d}F_{\un b}{}^{\ov a}{}_{\ov c}\big(-3G_{\un c}{}^{\ov b}{}_{\un a}{}^{\ov c\un e}+2G_{\un c}{}^{\ov c}{}_{\un a}{}^{\ov b\un e}\big)+D^{\un e}F_{\un b}{}^{\ov b}{}_{\ov c}\big(-2G_{\un c}{}^{\ov c\ov a}{}_{\un a}{}^{\un d}+G_{\un c}{}^{\ov a\un d\ov c}{}_{\un a}\big)+D_{\ov c}F_{\un b}{}^{\un d\un e}\big(\tfrac{1}{2}G_{\un c}{}^{\ov b\ov a\ov c}{}_{\un a}+\tfrac{1}{2}G_{\un c}{}^{\ov c}{}_{\un a}{}^{\ov b\ov a}\big)+D_{\un c}D_{\un a}F^{\un d\ov a}{}_{\ov c}\big(\tfrac{3}{2}G^{\ov b}{}_{\un b}{}^{\ov c\un e}-\tfrac{5}{4}G^{\ov b\un e\ov c}{}_{\un b}\big)+D_{\un c}D^{\un d}F_{\un a}{}^{\ov a}{}_{\ov c}\big(-3G^{\ov b}{}_{\un b}{}^{\ov c\un e}+2G^{\ov b\un e\ov c}{}_{\un b}\big)+D_{\un c}D_{\ov c}F^{\un e\ov a\ov b}\big(\tfrac{1}{2}G^{\ov c}{}_{\un a\un b}{}^{\un d}+\tfrac{1}{2}G^{\ov c}{}_{\un b\un a}{}^{\un d}\big)+G^{\ov a\ov b}{}_{\ov c\un b}\big(-\tfrac{1}{2}D_{\un c}D_{\un a}F^{\ov c\un d\un e}+D_{\un c}D^{\un d}F^{\ov c}{}_{\un a}{}^{\un e}\big)+G^{\ov b}{}_{\un b\ov c\un a}\big(\tfrac{1}{2}D_{\un c}D^{\un d}F^{\un e\ov a\ov c}+\tfrac{1}{4}D_{\un c}D^{\un e}F^{\un d\ov a\ov c}\big)+G_{\un c}{}^{\ov a\un e}{}_{\ov c\un b}\big(D_{\un a}F^{\un d\ov b\ov c}-D^{\un d}F_{\un a}{}^{\ov b\ov c}\big)+G_{\un b}{}^{\un e}\big(-\tfrac{1}{4}D_{\un c}D_{\un a}F^{\un d\ov a\ov b}+\tfrac{1}{2}D_{\un c}D^{\un d}F_{\un a}{}^{\ov a\ov b}\big)+G_{\un c\un a}{}^{\un e}\big(-\tfrac{1}{4}D_{\un b}F^{\un d\ov a\ov b}+\tfrac{1}{2}D^{\un d}F_{\un b}{}^{\ov a\ov b}\big)+G_{\un c}{}^{\un d}{}_{\un a}\big(\tfrac{1}{8}D_{\un b}F^{\un e\ov a\ov b}-\tfrac{1}{4}D^{\un e}F_{\un b}{}^{\ov a\ov b}\big)+G_{\un c}{}^{\un e}{}_{\un b}\big(-\tfrac{1}{8}D_{\un a}F^{\un d\ov a\ov b}%
+\tfrac{1}{4}D^{\un d}F_{\un a}{}^{\ov a\ov b}\big)-D_{\un c}F_{\un a}{}^{\un e}{}_{\un f}G^{\un d\ov b\un f\ov a}{}_{\un b}-D^{\un d}F_{\un a}{}^{\un e}{}_{\un f}G_{\un c}{}^{\ov b\un f\ov a}{}_{\un b}+D^{\un d}F^{\un e\ov a}{}_{\ov c}G_{\un c}{}^{\ov c}{}_{\un a}{}^{\ov b}{}_{\un b}-D_{\un f}F_{\un b}{}^{\un d\un e}G_{\un c}{}^{\ov b}{}_{\un a}{}^{\ov a\un f}-D_{\un c}D^{\un d}F_{\un a}{}^{\ov b}{}_{\ov c}G^{\ov a}{}_{\un b}{}^{\ov c\un e}-D_{\un c}D^{\un d}F_{\un a}{}^{\un e}{}_{\un f}G^{\ov a}{}_{\un b}{}^{\ov b\un f}\big]$\allowbreak\ 
$+G_{\ov a\un b\ov b\un d}\big[D_{\un c}D_{\ov c}F_{\un e}{}^{\ov a\ov b}\big(-G^{\ov c}{}_{\un a}{}^{\un d\un e}-\tfrac{1}{2}G^{\ov c\un e}{}_{\un a}{}^{\un d}-\tilde G^{\ov c\un d}{}_{\un a}{}^{\un e}\big)+D^{\ov a}F_{\un a\ov c\ov d}\big(-\tfrac{1}{4}G_{\un c}{}^{\ov d\ov c\ov b\un d}-\tfrac{1}{4}G_{\un c}{}^{\ov b\un d\ov d\ov c}\big)+D^{\ov a}F^{\un d}{}_{\ov c\ov d}\big(G_{\un c}{}^{\ov d\ov c\ov b}{}_{\un a}+G_{\un c}{}^{\ov b}{}_{\un a}{}^{\ov d\ov c}\big)+D^{\ov b}F_{\un a\ov c\ov d}\big(\tfrac{1}{2}G_{\un c}{}^{\ov d\ov c\ov a\un d}+\tfrac{1}{2}G_{\un c}{}^{\ov a\un d\ov d\ov c}\big)+D^{\ov b}F^{\un d}{}_{\ov c\ov d}\big(-\tfrac{1}{2}G_{\un c}{}^{\ov d\ov c\ov a}{}_{\un a}-\tfrac{1}{2}G_{\un c}{}^{\ov a}{}_{\un a}{}^{\ov d\ov c}\big)+D_{\un a}F_{\un e}{}^{\ov b}{}_{\ov c}\big(-\tfrac{1}{2}G_{\un c}{}^{\ov a\un d\ov c\un e}-\tfrac{3}{2}G_{\un c}{}^{\ov c\un e\ov a\un d}\big)+D^{\un d}F_{\un e}{}^{\ov a\ov b}\big(-\tfrac{1}{2}G_{\un c\un a}{}^{\un e}-\tfrac{1}{4}G_{\un c}{}^{\un e}{}_{\un a}\big)+D^{\un d}F_{\un e}{}^{\ov a}{}_{\ov c}\big(G_{\un c}{}^{\ov b\ov c}{}_{\un a}{}^{\un e}+G_{\un c}{}^{\ov b\un e\ov c}{}_{\un a}\big)+D^{\un d}F_{\un e}{}^{\ov b}{}_{\ov c}\big(-2G_{\un c}{}^{\ov a\ov c}{}_{\un a}{}^{\un e}-3G_{\un c}{}^{\ov c}{}_{\un a}{}^{\ov a\un e}\big)+D_{\un e}F_{\un a}{}^{\ov b}{}_{\ov c}\big(G_{\un c}{}^{\ov a\un d\ov c\un e}+3G_{\un c}{}^{\ov c\un e\ov a\un d}\big)+D_{\un e}F^{\un d\ov a\ov b}\big(\tfrac{1}{4}G_{\un c\un a}{}^{\un e}+\tfrac{1}{8}G_{\un c}{}^{\un e}{}_{\un a}\big)+D_{\un e}F^{\un d\ov b}{}_{\ov c}\big(\tfrac{1}{2}G_{\un c}{}^{\ov a\ov c}{}_{\un a}{}^{\un e}+G_{\un c}{}^{\ov c}{}_{\un a}{}^{\ov a\un e}\big)+D_{\ov c}F^{\un d\ov a}{}_{\ov d}\big(3G_{\un c}{}^{\ov d\ov b\ov c}{}_{\un a}+3G_{\un c}{}^{\ov c}{}_{\un a}{}^{\ov d\ov b}\big)%
+D_{\ov c}F^{\un d\ov b}{}_{\ov d}\big(\tfrac{3}{2}G_{\un c}{}^{\ov a\ov d\ov c}{}_{\un a}+\tfrac{3}{2}G_{\un c}{}^{\ov c}{}_{\un a}{}^{\ov a\ov d}\big)+D_{\un c}D^{\un d}F_{\un e}{}^{\ov b}{}_{\ov c}\big(\tfrac{5}{4}G^{\ov a}{}_{\un a}{}^{\ov c\un e}-2G^{\ov a\un e\ov c}{}_{\un a}\big)+G^{\ov a\ov b}{}_{\ov c\un e}\big(-\tfrac{1}{2}D_{\un c}D_{\un a}F^{\ov c\un d\un e}-D_{\un c}D^{\un e}F^{\ov c}{}_{\un a}{}^{\un d}\big)+G_{\un c}{}^{\ov b\un d}{}_{\ov c\un e}\big(\tfrac{3}{4}D_{\un a}F^{\un e\ov a\ov c}-D^{\un e}F_{\un a}{}^{\ov a\ov c}\big)+G_{\un a\un e}\big(-\tfrac{1}{4}D_{\un c}D^{\un d}F^{\un e\ov a\ov b}+\tfrac{1}{8}D_{\un c}D^{\un e}F^{\un d\ov a\ov b}\big)+G^{\un d}{}_{\un e}\big(\tfrac{5}{16}D_{\un c}D_{\un a}F^{\un e\ov a\ov b}-\tfrac{1}{2}D_{\un c}D^{\un e}F_{\un a}{}^{\ov a\ov b}\big)+D^{\un d}F_{\un a\un e\un f}G_{\un c}{}^{\ov b\un f\ov a\un e}-\tfrac{1}{4}D_{\un e}F_{\un a}{}^{\ov a\ov b}G_{\un c}{}^{\un d\un e}+D_{\un e}F_{\un a}{}^{\un d}{}_{\un f}G_{\un c}{}^{\ov a\un e\ov b\un f}+\tfrac{1}{2}D_{\un c}D^{\ov a}F_{\un a\ov c\ov d}G^{\ov c\ov d\ov b\un d}+D_{\un c}D^{\un d}F_{\un e}{}^{\ov a}{}_{\ov c}G^{\ov b\un e\ov c}{}_{\un a}+D_{\un c}D_{\un e}F^{\un d\ov a}{}_{\ov c}G^{\ov b}{}_{\un a}{}^{\ov c\un e}-\tfrac{3}{4}D_{\un c}D_{\un e}F^{\un d\ov b}{}_{\ov c}G^{\ov a}{}_{\un a}{}^{\ov c\un e}-D_{\un c}D_{\ov c}F^{\un d\ov a}{}_{\ov d}G^{\ov b\ov d\ov c}{}_{\un a}+\tfrac{1}{2}D_{\un c}D_{\ov c}F^{\un d\ov b}{}_{\ov d}G^{\ov a\ov d\ov c}{}_{\un a}\big]$\allowbreak\ 
$+G_{\un c\ov a\un d\ov b\un e}\big[D_{\ov c}F_{\un b}{}^{\ov a\ov b}\big(G^{\ov c\un d}{}_{\un a}{}^{\un e}-2G^{\ov c\un e}{}_{\un a}{}^{\un d}-\tilde G^{\ov c}{}_{\un a}{}^{\un d\un e}-\tilde G^{\ov c\un d}{}_{\un a}{}^{\un e}+\tilde G^{\ov c\un e}{}_{\un a}{}^{\un d}\big)+F_{\un b}{}^{\ov a}{}_{\ov c}\big(-G^{\un d\ov b\ov c}{}_{\un a}{}^{\un e}+\tfrac{1}{2}G_{\un a}{}^{\ov c\un d\ov b\un e}+G^{\un d\ov b}{}_{\un a}{}^{\ov c\un e}-G^{\un d\ov c}{}_{\un a}{}^{\ov b\un e}\big)+F_{\ov c\un b}{}^{\un e}\big(\tfrac{1}{2}F^{\ov c}{}_{\un a\un f}D^{\un f}F^{\un d\ov a\ov b}+2G^{\un d\ov b\ov a\ov c}{}_{\un a}+G_{\un a}{}^{\ov c\un d\ov a\ov b}-G^{\un d\ov c}{}_{\un a}{}^{\ov a\ov b}\big)+F_{\un b}{}^{\un e}{}_{\un f}\big(-G_{\un a}{}^{\ov a\un d\ov b\un f}+2G^{\un d\ov a}{}_{\un a}{}^{\ov b\un f}\big)+D_{\un b}F^{\un e\ov b}{}_{\ov c}\big(G^{\ov a}{}_{\un a}{}^{\ov c\un d}-\tfrac{1}{2}G^{\ov a\un d\ov c}{}_{\un a}\big)+D^{\un d}F^{\un e\ov a}{}_{\ov c}\big(\tfrac{1}{2}G^{\ov b}{}_{\un a}{}^{\ov c}{}_{\un b}+\tfrac{1}{2}G^{\ov b}{}_{\un b}{}^{\ov c}{}_{\un a}\big)+D^{\un d}F^{\un e\ov b}{}_{\ov c}\big(-\tfrac{1}{4}G^{\ov a}{}_{\un a}{}^{\ov c}{}_{\un b}+\tfrac{1}{4}G^{\ov a}{}_{\un b}{}^{\ov c}{}_{\un a}\big)+D^{\un e}F_{\un b}{}^{\ov b}{}_{\ov c}\big(-2G^{\ov a}{}_{\un a}{}^{\ov c\un d}+G^{\ov a\un d\ov c}{}_{\un a}\big)+D^{\un e}F^{\un d\ov a}{}_{\ov c}\big(-\tfrac{1}{4}G^{\ov b}{}_{\un a}{}^{\ov c}{}_{\un b}+\tfrac{1}{4}G^{\ov b}{}_{\un b}{}^{\ov c}{}_{\un a}\big)+D^{\un e}F^{\un d\ov b}{}_{\ov c}\big(\tfrac{1}{2}G^{\ov a}{}_{\un a}{}^{\ov c}{}_{\un b}+\tfrac{1}{2}G^{\ov a}{}_{\un b}{}^{\ov c}{}_{\un a}\big)+G_{\un a}{}^{\un d}\big(\tfrac{1}{8}D_{\un b}F^{\un e\ov a\ov b}-\tfrac{1}{4}D^{\un e}F_{\un b}{}^{\ov a\ov b}\big)+G_{\un b}{}^{\un d}\big(\tfrac{1}{8}D_{\un a}F^{\un e\ov a\ov b}%
-\tfrac{1}{4}D^{\un e}F_{\un a}{}^{\ov a\ov b}\big)+G_{\un b}{}^{\un e}\big(-\tfrac{1}{4}D_{\un a}F^{\un d\ov a\ov b}+\tfrac{1}{2}D^{\un d}F_{\un a}{}^{\ov a\ov b}\big)+\tfrac{1}{2}F_{\un a}{}^{\un e}{}_{\un f}G^{\un f\ov a\un d\ov b}{}_{\un b}+F_{\un b}{}^{\ov b}{}_{\ov c}G^{\un d\ov c\ov a}{}_{\un a}{}^{\un e}-\tfrac{1}{2}D_{\ov c}F^{\un d\ov a\ov b}G^{\ov c}{}_{\un b\un a}{}^{\un e}+D_{\ov c}F^{\un e\ov a\ov b}G^{\ov c}{}_{\un b\un a}{}^{\un d}\big]$\allowbreak\ 
$+G_{\ov a\ov b\ov c\un d}\big[D_{\un c}F_{\un a}{}^{\ov c}{}_{\ov d}\big(-G^{\ov d\ov b}{}_{\un b}{}^{\ov a\un d}+2G^{\ov d\ov b\un d\ov a}{}_{\un b}+\tfrac{1}{4}G_{\un b}{}^{\ov b\ov a\ov d\un d}-\tfrac{1}{2}G^{\un d\ov b\ov a\ov d}{}_{\un b}+\tfrac{1}{4}G_{\un b}{}^{\ov d\un d\ov b\ov a}-\tfrac{1}{2}G^{\un d\ov d}{}_{\un b}{}^{\ov b\ov a}\big)+F^{\ov c}{}_{\un a\un e}\big(-F_{\un b}{}^{\ov a}{}_{\ov d}D_{\un c}D^{\un d}F^{\un e\ov b\ov d}-\tfrac{1}{2}F_{\ov d\un b}{}^{\un d}D_{\un c}D^{\ov d}F^{\un e\ov a\ov b}\big)+D_{\un b}F^{\un d\ov c}{}_{\ov d}\big(-\tfrac{1}{4}G_{\un c}{}^{\ov b\ov a\ov d}{}_{\un a}-\tfrac{1}{4}G_{\un c}{}^{\ov d}{}_{\un a}{}^{\ov b\ov a}\big)+D_{\un c}F_{\un a}{}^{\un d}{}_{\un e}\big(G^{\ov c\ov a}{}_{\un b}{}^{\ov b\un e}+G^{\ov c\ov b\un e\ov a}{}_{\un b}\big)+D_{\un c}F_{\ov d\un a}{}^{\un d}\big(\tfrac{1}{2}G^{\ov c\ov b\ov a\ov d}{}_{\un b}+\tfrac{1}{2}G^{\ov d\ov b\ov a\ov c}{}_{\un b}\big)+D^{\un d}F_{\un b}{}^{\ov b}{}_{\ov d}\big(G_{\un c}{}^{\ov d\ov a\ov c}{}_{\un a}+G_{\un c}{}^{\ov c}{}_{\un a}{}^{\ov d\ov a}\big)+D^{\un d}F_{\un b}{}^{\ov c}{}_{\ov d}\big(\tfrac{1}{2}G_{\un c}{}^{\ov b\ov a\ov d}{}_{\un a}+\tfrac{1}{2}G_{\un c}{}^{\ov d}{}_{\un a}{}^{\ov b\ov a}\big)+D_{\un c}D_{\ov d}F^{\un d\ov a\ov b}\big(\tfrac{1}{4}G^{\ov c}{}_{\un a}{}^{\ov d}{}_{\un b}+\tfrac{1}{4}G^{\ov c}{}_{\un b}{}^{\ov d}{}_{\un a}\big)+G^{\ov a\ov b}{}_{\ov d\un b}\big(\tfrac{1}{4}D_{\un c}D_{\un a}F^{\un d\ov c\ov d}-\tfrac{1}{2}D_{\un c}D^{\un d}F_{\un a}{}^{\ov c\ov d}\big)+G_{\un c}{}^{\ov b}{}_{\un e}{}^{\ov a}{}_{\un b}\big(\tfrac{1}{2}D_{\un a}F^{\ov c\un d\un e}-D^{\un d}F^{\ov c}{}_{\un a}{}^{\un e}\big)+\tfrac{1}{2}F^{\ov c\un d}{}_{\un e}F_{\un b}{}^{\ov a}{}_{\ov d}D_{\un c}D_{\un a}F^{\un e\ov b\ov d}-\tfrac{1}{2}F_{\ov d\un a\un e}F^{\ov d}{}_{\un b}{}^{\un d}D_{\un c}D^{\ov c}F^{\un e\ov a\ov b}%
+\tfrac{1}{4}D^{\ov c}F_{\un b}{}^{\ov a\ov b}G_{\un c\un a}{}^{\un d}-D^{\ov c}F^{\un d\ov b}{}_{\ov d}G_{\un c}{}^{\ov d}{}_{\un a}{}^{\ov a}{}_{\un b}-D_{\un c}F^{\ov c}{}_{\un a\un e}G^{\un d\ov b\un e\ov a}{}_{\un b}+\tfrac{1}{2}D_{\un c}F^{\ov c\un d}{}_{\un e}G_{\un a}{}^{\ov b\un e\ov a}{}_{\un b}+\tfrac{1}{2}D_{\ov d}F_{\un b}{}^{\ov a\ov b}G_{\un c}{}^{\ov d}{}_{\un a}{}^{\ov c\un d}+\tfrac{1}{2}D_{\ov d}F^{\un d\ov a\ov b}G_{\un c}{}^{\ov c}{}_{\un a}{}^{\ov d}{}_{\un b}+\tfrac{1}{4}D_{\un c}D^{\ov c}F_{\un a}{}^{\ov a\ov b}G_{\un b}{}^{\un d}+\tfrac{1}{2}D_{\un c}D^{\ov c}F^{\un d\ov a}{}_{\ov d}G^{\ov b}{}_{\un b}{}^{\ov d}{}_{\un a}-D_{\un c}D^{\un d}F_{\un a}{}^{\ov b}{}_{\ov d}G^{\ov a\ov d\ov c}{}_{\un b}\big]$\allowbreak\ 
$+G_{\un c\ov a\un d\ov b\ov c}\big[F_{\un a}{}^{\un d}{}_{\un e}\big(G^{\ov a\ov b}{}_{\un b}{}^{\ov c\un e}+G^{\ov a\ov c\un e\ov b}{}_{\un b}-\tfrac{1}{2}\tilde G^{\ov c\ov b}{}_{\un b}{}^{\ov a\un e}+\tfrac{1}{2}\tilde G^{\ov c\ov b\un e\ov a}{}_{\un b}\big)+F_{\un b}{}^{\ov b}{}_{\ov d}\big(\tfrac{1}{2}G_{\un a}{}^{\ov c\ov d\ov a\un d}-G^{\un d\ov c\ov d\ov a}{}_{\un a}+\tfrac{1}{2}G_{\un a}{}^{\ov a\un d\ov c\ov d}-G^{\un d\ov a}{}_{\un a}{}^{\ov c\ov d}\big)+F_{\un b}{}^{\ov c}{}_{\ov d}\big(G^{\ov a\ov d\un d\ov b}{}_{\un a}-\tfrac{1}{2}\tilde G^{\ov d\ov b}{}_{\un a}{}^{\ov a\un d}+\tilde G^{\ov d\ov b\un d\ov a}{}_{\un a}\big)+F_{\un a}{}^{\ov b}{}_{\ov d}\big(-\tfrac{1}{2}\tilde G^{\ov c\ov d}{}_{\un b}{}^{\ov a\un d}+\tilde G^{\ov c\ov d\un d\ov a}{}_{\un b}\big)+F_{\un b}{}^{\ov a}{}_{\ov d}\big(\tfrac{1}{4}G_{\un a}{}^{\ov d\un d\ov c\ov b}-\tfrac{1}{2}G^{\un d\ov d}{}_{\un a}{}^{\ov c\ov b}\big)+F_{\ov d\un a}{}^{\un d}\big(\tfrac{1}{2}G^{\ov a\ov c\ov b\ov d}{}_{\un b}+\tfrac{1}{2}G^{\ov d\ov c\ov b\ov a}{}_{\un b}\big)+D_{\ov d}F_{\un b}{}^{\ov b\ov c}\big(-\tfrac{1}{2}G^{\ov a}{}_{\un a}{}^{\ov d\un d}+\tfrac{1}{4}G^{\ov a\un d\ov d}{}_{\un a}\big)+D_{\ov d}F^{\un d\ov b\ov c}\big(\tfrac{1}{4}G^{\ov a}{}_{\un a}{}^{\ov d}{}_{\un b}+\tfrac{1}{4}G^{\ov a}{}_{\un b}{}^{\ov d}{}_{\un a}\big)+G^{\ov b\ov c}{}_{\ov d\un b}\big(\tfrac{1}{4}D_{\un a}F^{\un d\ov a\ov d}-\tfrac{1}{2}D^{\un d}F_{\un a}{}^{\ov a\ov d}\big)-F^{\ov a}{}_{\un b\un e}G^{\un d\ov c}{}_{\un a}{}^{\ov b\un e}-\tfrac{1}{8}F_{\un a}{}^{\ov b\ov c}G^{\ov a}{}_{\un b}{}^{\un d}+\tfrac{1}{8}D^{\ov a}F_{\un a}{}^{\ov b\ov c}G_{\un b}{}^{\un d}+\tfrac{1}{2}D^{\ov a}F^{\un d\ov b}{}_{\ov d}G^{\ov c}{}_{\un b}{}^{\ov d}{}_{\un a}-\tfrac{1}{2}D^{\ov a}F^{\un d\ov c}{}_{\ov d}G^{\ov b}{}_{\un a}{}^{\ov d}{}_{\un b}%
-\tfrac{1}{4}D_{\un a}F_{\un e}{}^{\ov b\ov c}G^{\ov a}{}_{\un b}{}^{\un d\un e}+\tfrac{1}{2}D^{\un d}F_{\un e}{}^{\ov b\ov c}G^{\ov a}{}_{\un b\un a}{}^{\un e}\big]$\allowbreak\ 
$+D_{\ov a}F_{\un d\ov b\ov c}\big[G^{\ov b\ov c}{}_{\ov d\un b}\big(\tfrac{1}{2}G_{\un c}{}^{\ov a\ov d}{}_{\un a}{}^{\un d}-G_{\un c}{}^{\ov a}{}_{\un a}{}^{\ov d\un d}\big)+G^{\ov b}{}_{\ov d}{}^{\ov a}{}_{\un b}\big(-3G_{\un c}{}^{\ov c}{}_{\un a}{}^{\ov d\un d}-2G_{\un c}{}^{\ov d\un d\ov c}{}_{\un a}\big)+G^{\ov a}{}_{\un b}{}^{\un d}{}_{\un e}\big(2G_{\un c}{}^{\ov b}{}_{\un a}{}^{\ov c\un e}-G_{\un c}{}^{\ov b\un e\ov c}{}_{\un a}\big)+G_{\un b}{}^{\un d}\big(-\tfrac{1}{4}G_{\un c}{}^{\ov c\ov b\ov a}{}_{\un a}-\tfrac{1}{4}G_{\un c}{}^{\ov a}{}_{\un a}{}^{\ov c\ov b}\big)+\tfrac{1}{8}G^{\ov b\ov c\ov a}{}_{\un a}G_{\un c}{}^{\un d}{}_{\un b}+\tfrac{1}{4}G^{\ov b\ov c\ov a}{}_{\un b}G_{\un c\un a}{}^{\un d}-\tfrac{1}{2}G^{\ov b\ov c}{}_{\ov d\un a}G_{\un c}{}^{\ov d\un d\ov a}{}_{\un b}+\tfrac{1}{2}G^{\ov b}{}_{\ov d}{}^{\ov a}{}_{\un a}G_{\un c}{}^{\ov c\un d\ov d}{}_{\un b}+G^{\ov c}{}_{\ov d}{}^{\ov a}{}_{\un a}G_{\un c}{}^{\ov d\un d\ov b}{}_{\un b}-\tfrac{1}{4}G^{\ov a}{}_{\un a\ov d\un b}G_{\un c}{}^{\ov c\ov b\ov d\un d}-\tfrac{1}{2}G^{\ov b}{}_{\un a\ov d\un b}G_{\un c}{}^{\ov c\ov d\ov a\un d}-\tfrac{1}{2}G^{\ov c}{}_{\un b\ov d\un a}G_{\un c}{}^{\ov d\ov b\ov a\un d}-G^{\ov a\un d}{}_{\un a\un e}G_{\un c}{}^{\ov c\un e\ov b}{}_{\un b}+G^{\ov a\un d}{}_{\un b\un e}G_{\un c}{}^{\ov c}{}_{\un a}{}^{\ov b\un e}+\tilde G^{\ov a}{}_{\un e\un a}{}^{\un d}G_{\un c}{}^{\ov b\un e\ov c}{}_{\un b}-\tilde G^{\ov a}{}_{\un e\un b}{}^{\un d}G_{\un c}{}^{\ov b}{}_{\un a}{}^{\ov c\un e}\big]$\allowbreak\ 
$+G_{\ov a\un a\ov b\un d}\big[F_{\ov c}{}^{\un d}{}_{\un e}\big(-\tfrac{1}{2}F_{\un b}{}^{\ov a}{}_{\ov d}D_{\un c}D^{\ov c}F^{\un e\ov b\ov d}+F_{\un b}{}^{\ov b}{}_{\ov d}D_{\un c}D^{\ov c}F^{\un e\ov a\ov d}\big)+D^{\un d}F_{\un e}{}^{\ov b}{}_{\ov c}\big(-G_{\un c}{}^{\ov a\un e\ov c}{}_{\un b}+\tfrac{3}{4}G_{\un c}{}^{\ov c\un e\ov a}{}_{\un b}\big)+D_{\un e}F^{\un d\ov b}{}_{\ov c}\big(G_{\un c}{}^{\ov a\un e\ov c}{}_{\un b}-\tfrac{5}{4}G_{\un c}{}^{\ov c\un e\ov a}{}_{\un b}\big)+D_{\un c}D_{\ov c}F_{\un e}{}^{\ov a\ov b}\big(-G^{\ov c}{}_{\un b}{}^{\un d\un e}-\tfrac{1}{2}G^{\ov c\un e}{}_{\un b}{}^{\un d}\big)+G_{\un b\un e}\big(-\tfrac{1}{4}D_{\un c}D^{\un d}F^{\un e\ov a\ov b}+\tfrac{1}{8}D_{\un c}D^{\un e}F^{\un d\ov a\ov b}\big)+G_{\un c}{}^{\un d}{}_{\un e}\big(\tfrac{1}{8}D_{\un b}F^{\un e\ov a\ov b}-\tfrac{1}{4}D^{\un e}F_{\un b}{}^{\ov a\ov b}\big)+G_{\un c\un e\un b}\big(-\tfrac{1}{4}D^{\un d}F^{\un e\ov a\ov b}+\tfrac{1}{8}D^{\un e}F^{\un d\ov a\ov b}\big)-\tfrac{1}{4}D^{\ov a}F_{\un b\ov c\ov d}G_{\un c}{}^{\ov d\ov c\ov b\un d}+\tfrac{1}{2}D^{\ov b}F_{\un b\ov c\ov d}G_{\un c}{}^{\ov d\ov c\ov a\un d}+2D_{\un e}F^{\un d\ov a}{}_{\ov c}G_{\un c}{}^{\ov c\un e\ov b}{}_{\un b}-\tfrac{1}{2}D_{\un c}D^{\ov a}F^{\un d}{}_{\ov c\ov d}G^{\ov c\ov d\ov b}{}_{\un b}-2D_{\un c}D_{\ov c}F^{\un d\ov a}{}_{\ov d}G^{\ov b\ov d\ov c}{}_{\un b}\big]$\allowbreak\ 
$+F_{\ov a\un d\un e}\big[G_{\un c\ov b\un a\ov c}{}^{\un d}\big(2G^{\ov a\ov b\un e\ov c}{}_{\un b}-\tilde G^{\ov b\ov c}{}_{\un b}{}^{\ov a\un e}-\tfrac{1}{2}G_{\un b}{}^{\ov c\ov b\ov a\un e}+G^{\un e\ov c\ov b\ov a}{}_{\un b}-\tfrac{1}{2}G_{\un b}{}^{\ov a\un e\ov c\ov b}+G^{\un e\ov a}{}_{\un b}{}^{\ov c\ov b}\big)+F_{\ov b\un b}{}^{\un e}\big(\tfrac{1}{2}D^{\ov b}F^{\ov a}{}_{\un a\un f}G_{\un c}{}^{\un f\un d}+\tfrac{1}{2}D_{\un c}F^{\ov a}{}_{\un a\un f}G^{\ov b\un f\un d}+\tfrac{1}{2}D_{\un c}F^{\ov b}{}_{\un a\un f}G^{\ov a\un f\un d}+\tfrac{1}{2}D_{\un c}D^{\ov b}F^{\ov a}{}_{\un a\un f}G^{\un d\un f}\big)+G_{\ov b\un b}{}^{\un d}\big(-\tfrac{1}{2}G_{\un c}{}^{\ov a\ov b}{}_{\un a}{}^{\un e}+G_{\un c}{}^{\ov a}{}_{\un a}{}^{\ov b\un e}-\tfrac{1}{4}G_{\un c}{}^{\ov a\un e\ov b}{}_{\un a}\big)-G^{\ov a}{}_{\ov b}{}^{\un e}{}_{\ov c}{}^{\un d}G_{\un c}{}^{\ov c}{}_{\un a}{}^{\ov b}{}_{\un b}-\tfrac{1}{8}G^{\ov a}{}_{\un a}{}^{\un d}G_{\un c}{}^{\un e}{}_{\un b}-\tfrac{1}{4}G_{\ov b\un a}{}^{\un d}G_{\un c}{}^{\ov a\un e\ov b}{}_{\un b}\big]$\allowbreak\ 
$+G_{\un c\ov a\ov b\ov c\un d}\big[F_{\un b}{}^{\ov a}{}_{\ov d}\big(\tfrac{1}{2}G_{\un a}{}^{\ov b\ov d\ov c\un d}-G^{\un d\ov b\ov d\ov c}{}_{\un a}+\tfrac{1}{2}G_{\un a}{}^{\ov c\un d\ov b\ov d}-G^{\un d\ov c}{}_{\un a}{}^{\ov b\ov d}\big)+F_{\un b}{}^{\ov b}{}_{\ov d}\big(G^{\ov c\ov d\un d\ov a}{}_{\un a}-\tfrac{1}{2}\tilde G^{\ov d\ov a}{}_{\un a}{}^{\ov c\un d}\big)+F_{\ov d\un a}{}^{\un d}\big(\tfrac{1}{2}G^{\ov c\ov b\ov a\ov d}{}_{\un b}+\tfrac{1}{2}G^{\ov d\ov b\ov a\ov c}{}_{\un b}\big)+G^{\ov a\ov b}{}_{\ov d\un b}\big(\tfrac{1}{4}D_{\un a}F^{\un d\ov c\ov d}-\tfrac{1}{2}D^{\un d}F_{\un a}{}^{\ov c\ov d}\big)-F^{\ov c}{}_{\un b\un e}G^{\un d\ov b}{}_{\un a}{}^{\ov a\un e}-\tfrac{1}{8}F_{\un a}{}^{\ov a\ov b}G^{\ov c}{}_{\un b}{}^{\un d}-\tfrac{1}{2}F_{\un a}{}^{\ov a}{}_{\ov d}\tilde G^{\ov b\ov d}{}_{\un b}{}^{\ov c\un d}+\tfrac{1}{8}D^{\ov c}F_{\un a}{}^{\ov a\ov b}G_{\un b}{}^{\un d}+\tfrac{1}{8}D^{\ov c}F_{\un b}{}^{\ov a\ov b}G_{\un a}{}^{\un d}\big]$\allowbreak\ 
$+G_{\un d\un e}\big[D_{\un c}F_{\un a}{}^{\un d}{}_{\un f}\big(-\tfrac{1}{8}G_{\un b}{}^{\un e\un f}+\tfrac{1}{4}G^{\un e}{}_{\un b}{}^{\un f}\big)+D^{\un e}F_{\un b\ov a\ov b}\big(-\tfrac{1}{4}G_{\un c}{}^{\ov b\ov a}{}_{\un a}{}^{\un d}-\tfrac{1}{2}G_{\un c}{}^{\ov a}{}_{\un a}{}^{\ov b\un d}\big)+D_{\un c}D_{\un a}F_{\ov a}{}^{\un e}{}_{\un f}\big(\tfrac{1}{4}G^{\ov a}{}_{\un b}{}^{\un d\un f}+\tfrac{1}{4}G^{\ov a\un f}{}_{\un b}{}^{\un d}\big)+D_{\un c}D_{\un f}F_{\ov a\un a}{}^{\un e}\big(\tfrac{1}{2}G^{\ov a}{}_{\un b}{}^{\un d\un f}+\tfrac{1}{2}G^{\ov a\un f}{}_{\un b}{}^{\un d}\big)-\tfrac{5}{16}D_{\un b}F^{\un d}{}_{\ov a\ov b}G_{\un c}{}^{\ov b}{}_{\un a}{}^{\ov a\un e}+\tfrac{1}{8}D_{\un b}F^{\un e}{}_{\ov a\ov b}G_{\un c}{}^{\ov b\ov a}{}_{\un a}{}^{\un d}-\tfrac{1}{4}D^{\un d}F_{\un a\ov a\ov b}G_{\un c}{}^{\ov b\un e\ov a}{}_{\un b}\big]$\allowbreak\ 
$+G_{\un c\un d\un e}\big[F_{\un b}{}^{\un e}{}_{\un f}\big(-\tfrac{1}{8}G_{\un a}{}^{\un d\un f}+\tfrac{1}{4}G^{\un d}{}_{\un a}{}^{\un f}\big)+F_{\un b\ov a\ov b}\big(\tfrac{5}{16}G_{\un a}{}^{\ov b\un d\ov a\un e}-\tfrac{1}{2}G^{\un d\ov b}{}_{\un a}{}^{\ov a\un e}\big)+D_{\un a}F_{\ov a}{}^{\un d}{}_{\un f}\big(\tfrac{1}{4}G^{\ov a}{}_{\un b}{}^{\un e\un f}+\tfrac{1}{4}G^{\ov a\un f}{}_{\un b}{}^{\un e}\big)+D_{\un f}F_{\ov a\un a}{}^{\un d}\big(\tfrac{1}{2}G^{\ov a}{}_{\un b}{}^{\un e\un f}+\tfrac{1}{2}G^{\ov a\un f}{}_{\un b}{}^{\un e}\big)+\tfrac{1}{8}F_{\ov a\un b}{}^{\un e}G^{\ov a}{}_{\un a}{}^{\un d}\big]$\allowbreak\ 
$+G_{\ov a\un d\un e}\big[F_{\ov b\un b}{}^{\un e}\big(\tfrac{1}{2}G_{\un c}{}^{\ov b}{}_{\un a}{}^{\ov a\un d}-\tfrac{1}{2}G_{\un c}{}^{\ov b\un d\ov a}{}_{\un a}\big)+D_{\un c}F_{\un a}{}^{\un d}{}_{\un f}\big(\tfrac{1}{2}G^{\ov a}{}_{\un b}{}^{\un e\un f}+\tfrac{1}{2}G^{\ov a\un f}{}_{\un b}{}^{\un e}\big)+\tfrac{1}{8}F^{\ov a}{}_{\un b}{}^{\un e}G_{\un c}{}^{\un d}{}_{\un a}+\tfrac{1}{2}D_{\un c}F_{\un a}{}^{\ov a}{}_{\ov b}\tilde G^{\ov b\un e}{}_{\un b}{}^{\un d}\big]$\allowbreak\ 
$+D_{\un d}F_{\un e\ov a\ov b}\big[\tfrac{1}{2}G_{\ov c}{}^{\un d}{}_{\un b}{}^{\un e}G_{\un c}{}^{\ov c}{}_{\un a}{}^{\ov b\ov a}-\tfrac{1}{2}G_{\un c}{}^{\ov a}{}_{\un a}{}^{\ov b\un d}G_{\un b}{}^{\un e}+\tfrac{1}{4}G_{\un c}{}^{\ov a}{}_{\un a}{}^{\ov b\un e}G_{\un b}{}^{\un d}-\tfrac{1}{4}G_{\un c}{}^{\ov b\un d\ov a}{}_{\un b}G_{\un a}{}^{\un e}+\tfrac{1}{8}G_{\un c}{}^{\ov b\un e\ov a}{}_{\un b}G_{\un a}{}^{\un d}\big]$\allowbreak\ 
$+F_{\un b\un d\un e}\big[G_{\ov a\ov b}{}^{\un d}{}_{\ov c}{}^{\un e}\big(-2G_{\un c}{}^{\ov b\ov c\ov a}{}_{\un a}-2G_{\un c}{}^{\ov a}{}_{\un a}{}^{\ov b\ov c}\big)-\tfrac{1}{2}\tilde G_{\ov a\ov b}{}^{\un e}{}_{\ov c}{}^{\un d}G_{\un c}{}^{\ov c}{}_{\un a}{}^{\ov b\ov a}+\tfrac{1}{2}G_{\un c\ov a\un a\ov b\un f}G^{\un d\ov b\un f\ov a\un e}\big]$\allowbreak\ 
$+F_{\un b\ov a\ov b}G_{\un c}{}^{\ov b}{}_{\ov c\un d\un e}\big(G_{\un a}{}^{\ov a\un d\ov c\un e}-G^{\un d\ov a}{}_{\un a}{}^{\ov c\un e}\big)$\allowbreak\ 
$+D_{\un c}F_{\ov a\un a\un d}G_{\un e}{}^{\un d}{}_{\un f}\big(-\tfrac{1}{2}G^{\ov a}{}_{\un b}{}^{\un e\un f}+\tfrac{1}{2}G^{\ov a\un e}{}_{\un b}{}^{\un f}\big)$\allowbreak\ 
$+D_{\un c}F_{\ov a\un d\un e}G_{\un a}{}^{\un d}{}_{\un f}\big(-\tfrac{1}{4}G^{\ov a}{}_{\un b}{}^{\un e\un f}+\tfrac{1}{4}G^{\ov a\un e}{}_{\un b}{}^{\un f}\big)$\allowbreak\ 
$+D_{\un c}D_{\ov a}F_{\un d\ov b\ov c}\big[\tfrac{1}{8}G^{\ov b\ov c\ov a}{}_{\un a}G_{\un b}{}^{\un d}+\tfrac{1}{8}G^{\ov b\ov c\ov a}{}_{\un b}G_{\un a}{}^{\un d}\big]$\allowbreak\ 
$+\tfrac{1}{2}F_{\un a\un d\un e}G_{\un c\ov a\un f\ov b\un b}G^{\un d\ov a\un f\ov b\un e}$\allowbreak\ 
$+F_{\un d\un e\un f}G_{\un c\ov a\un a\ov b}{}^{\un f}G^{\un d\ov a}{}_{\un b}{}^{\ov b\un e}$\allowbreak\ 
$-2F_{\ov a\un b\un d}G^{\ov a}{}_{\ov b\un e\ov c}{}^{\un d}G_{\un c}{}^{\ov c\ov b}{}_{\un a}{}^{\un e}$\allowbreak\ 
$+\tfrac{1}{2}D_{\un c}F_{\un a\un d\un e}G_{\ov a\un b\un f}G^{\ov a\un d\un e\un f}$
\end{flushleft}

\medskip\noindent\textit{Terms with 6 fluxes and 1 derivative (245 terms).}\nopagebreak
\begin{flushleft}\scriptsize
$F_{\un d\ov a\ov b}\big[F_{\un e\ov c\ov d}\big(G^{\ov a}{}_{\un b}{}^{\ov d}{}_{\un a}\{-G_{\un c}{}^{\ov b\ov c\un e\un d}-\tfrac{5}{4}G_{\un c}{}^{\ov c\un e\ov b\un d}\}+G^{\ov a}{}_{\un b\un a}{}^{\un e}\{\tfrac{1}{4}G_{\un c}{}^{\ov d\ov c\ov b\un d}+\tfrac{1}{4}G_{\un c}{}^{\ov b\un d\ov d\ov c}\}+G^{\ov b}{}_{\un a\un b}{}^{\un e}\{-\tfrac{1}{4}G_{\un c}{}^{\ov d\ov c\ov a\un d}-\tfrac{1}{4}G_{\un c}{}^{\ov a\un d\ov d\ov c}\}+G_{\un c}{}^{\ov b}{}_{\un a}{}^{\ov d\ov c}\{-G^{\ov a}{}_{\un b}{}^{\un d\un e}+\tfrac{1}{2}\tilde G^{\ov a\un e}{}_{\un b}{}^{\un d}\}+G^{\ov a\un e\ov d}{}_{\un a}G_{\un c}{}^{\ov b\un d\ov c}{}_{\un b}+3G^{\ov b\un d\ov c}{}_{\un b}G_{\un c}{}^{\ov d}{}_{\un a}{}^{\ov a\un e}-2G^{\ov b\un d\ov c\un e}G_{\un c}{}^{\ov d}{}_{\un a}{}^{\ov a}{}_{\un b}-\tfrac{1}{2}G^{\ov c\un d\ov d}{}_{\un b}G_{\un c}{}^{\ov b}{}_{\un a}{}^{\ov a\un e}-\tfrac{1}{2}G^{\ov b\un d}{}_{\un b}{}^{\un e}G_{\un c}{}^{\ov a}{}_{\un a}{}^{\ov d\ov c}\big)+F_{\ov c\un b\un e}\big(G^{\ov a\un e\ov b}{}_{\un f}\{-\tfrac{1}{2}F^{\ov c}{}_{\un a\un g}D_{\un c}F^{\un d\un f\un g}-\tfrac{1}{2}F^{\un d\un f}{}_{\un g}D_{\un c}F^{\ov c}{}_{\un a}{}^{\un g}\}+G^{\ov a\un e}{}_{\ov d}{}^{\un d}\{-2G_{\un c}{}^{\ov b\ov d\ov c}{}_{\un a}-2G_{\un c}{}^{\ov c}{}_{\un a}{}^{\ov b\ov d}\}+G^{\ov b\un d}{}_{\ov d}{}^{\un e}\{2G_{\un c}{}^{\ov d\ov a\ov c}{}_{\un a}+2G_{\un c}{}^{\ov c}{}_{\un a}{}^{\ov d\ov a}\}+G_{\un c}{}^{\ov b}{}_{\un f}{}^{\ov a\un e}\{2G^{\ov c\un d}{}_{\un a}{}^{\un f}-\tilde G^{\ov c}{}_{\un a}{}^{\un d\un f}\}-\tfrac{1}{8}G^{\ov a\ov b\ov c}{}_{\un a}G_{\un c}{}^{\un d\un e}\big)+G^{\ov a}{}_{\un b\ov c\un e}\big(F^{\un d\ov b}{}_{\ov d}\{2G_{\un c}{}^{\ov d\ov c}{}_{\un a}{}^{\un e}-G_{\un c}{}^{\ov d}{}_{\un a}{}^{\ov c\un e}\}+D_{\un c}F^{\un e\ov c}{}_{\ov d}\{-G^{\ov b}{}_{\un a}{}^{\ov d\un d}%
+G^{\ov b\un d\ov d}{}_{\un a}\}-F_{\un a}{}^{\un e}{}_{\un f}G_{\un c}{}^{\ov b\ov c\un f\un d}+2F^{\un d\un e}{}_{\un f}G_{\un c}{}^{\ov b}{}_{\un a}{}^{\ov c\un f}-2D_{\un c}F_{\un a}{}^{\un e}{}_{\un f}G^{\ov b\un d\ov c\un f}-\tfrac{1}{8}D_{\un c}F^{\un d\ov b\ov c}G_{\un a}{}^{\un e}+D_{\un c}F^{\un d\un e}{}_{\un f}G^{\ov b}{}_{\un a}{}^{\ov c\un f}\big)+F_{\un b\un e\un f}\big(G_{\un c}{}^{\ov b}{}_{\un a\ov c}{}^{\un f}\{-2G^{\ov a\un d\ov c\un e}+G^{\ov a\un e\ov c\un d}\}+\tfrac{3}{2}G^{\ov a\un e}{}_{\ov c}{}^{\un f}G_{\un c}{}^{\ov b}{}_{\un a}{}^{\ov c\un d}-\tfrac{1}{4}G^{\ov a\un f\ov b}{}_{\un a}G_{\un c}{}^{\un d\un e}+2G^{\ov a\un f}{}_{\ov c}{}^{\un e}G_{\un c}{}^{\ov b\ov c}{}_{\un a}{}^{\un d}+G^{\ov b}{}_{\un a\ov c}{}^{\un e}G_{\un c}{}^{\ov a\un d\ov c\un f}-\tfrac{1}{2}G^{\ov b\un d}{}_{\ov c}{}^{\un e}G_{\un c}{}^{\ov c}{}_{\un a}{}^{\ov a\un f}-\tfrac{1}{2}G_{\un c}{}^{\ov b}{}_{\un a}{}^{\ov a\un f}G^{\un d\un e}\big)+F_{\un b\ov c\ov d}\big(G^{\ov a}{}_{\un e}{}^{\ov d}{}_{\un a}\{G_{\un c}{}^{\ov b\ov c\un d\un e}-\tfrac{1}{2}G_{\un c}{}^{\ov b\un d\ov c\un e}\}+G^{\ov b\un d\ov c}{}_{\un e}\{G_{\un c}{}^{\ov d\ov a}{}_{\un a}{}^{\un e}-G_{\un c}{}^{\ov d}{}_{\un a}{}^{\ov a\un e}\}-\tfrac{1}{2}G^{\ov a}{}_{\un e}{}^{\ov b}{}_{\un a}G_{\un c}{}^{\ov d\un d\ov c\un e}+G^{\ov b}{}_{\un a}{}^{\ov c}{}_{\un e}G_{\un c}{}^{\ov d\ov a\un d\un e}-\tfrac{1}{2}G^{\ov c\un d\ov d}{}_{\un e}G_{\un c}{}^{\ov b\ov a}{}_{\un a}{}^{\un e}-\tfrac{1}{2}G^{\ov c}{}_{\un e\un a}{}^{\un d}G_{\un c}{}^{\ov d\un e\ov b\ov a}\big)+F_{\un a}{}^{\un d}{}_{\un e}\big(G_{\un c\ov c\un f}{}^{\ov a}{}_{\un b}\{G^{\ov b\un e\ov c\un f}-G^{\ov b\un f\ov c\un e}\}+\tfrac{1}{4}G^{\ov a}{}_{\un b}{}^{\ov b}{}_{\un f}G_{\un c}{}^{\un f\un e}+\tfrac{1}{8}G^{\ov a}{}_{\un f}{}^{\ov b\un e}G_{\un c}{}^{\un f}{}_{\un b}%
+\tfrac{1}{4}G_{\un c}{}^{\ov b}{}_{\un f}{}^{\ov a}{}_{\un b}G^{\un e\un f}\big)+G_{\un b\un e}\big(\tfrac{1}{4}F^{\un d\un e}{}_{\un f}G_{\un c}{}^{\ov b}{}_{\un a}{}^{\ov a\un f}+\tfrac{1}{4}D_{\un c}F_{\un a}{}^{\un d}{}_{\un f}G^{\ov a\un e\ov b\un f}+\tfrac{3}{8}D_{\un c}F^{\un d\ov a}{}_{\ov c}G^{\ov b}{}_{\un a}{}^{\ov c\un e}-\tfrac{3}{8}D_{\un c}F^{\un d\ov b}{}_{\ov c}G^{\ov a\un e\ov c}{}_{\un a}+\tfrac{1}{8}D_{\un c}F^{\un d\un e}{}_{\un f}G^{\ov a\un f\ov b}{}_{\un a}\big)+F_{\un a\un e\un f}\big(G_{\un c\ov c}{}^{\un e\ov b\ov a}\{\tfrac{1}{2}G^{\ov c}{}_{\un b}{}^{\un d\un f}+\tfrac{1}{2}G^{\ov c\un f}{}_{\un b}{}^{\un d}\}-G^{\ov b}{}_{\un b\ov c}{}^{\un e}G_{\un c}{}^{\ov c\un d\ov a\un f}+G^{\ov b\un f}{}_{\ov c}{}^{\un e}G_{\un c}{}^{\ov c\un d\ov a}{}_{\un b}\big)+F_{\un b}{}^{\un d}{}_{\un e}\big(-\tfrac{1}{8}G^{\ov a\un e\ov b}{}_{\un f}G_{\un c}{}^{\un f}{}_{\un a}+\tfrac{1}{4}G^{\ov a}{}_{\un f}{}^{\ov b\un e}G_{\un c\un a}{}^{\un f}+\tfrac{1}{4}G_{\un c}{}^{\ov b\ov a}{}_{\un a\un f}G^{\un e\un f}-\tfrac{1}{8}G_{\un c}{}^{\ov b}{}_{\un f}{}^{\ov a\un e}G_{\un a}{}^{\un f}\big)+D_{\un c}F_{\un e\ov c\ov d}\big(G^{\ov a\ov b\ov d}{}_{\un a}\{-\tfrac{1}{2}G^{\ov c}{}_{\un b}{}^{\un d\un e}-\tfrac{1}{4}G^{\ov c\un e}{}_{\un b}{}^{\un d}\}-\tfrac{5}{4}G^{\ov a}{}_{\un b}{}^{\ov d}{}_{\un a}G^{\ov b\un d\ov c\un e}+2G^{\ov a\un e\ov d}{}_{\un a}G^{\ov b\un d\ov c}{}_{\un b}\big)+G^{\ov a}{}_{\un e\ov c\un b}\big(3F^{\un d\ov b}{}_{\ov d}G_{\un c}{}^{\ov d}{}_{\un a}{}^{\ov c\un e}-\tfrac{3}{2}D_{\un c}F_{\un a}{}^{\un d}{}_{\un f}G^{\ov b\un f\ov c\un e}-D_{\un c}F_{\un a}{}^{\un e}{}_{\un f}G^{\ov b\un f\ov c\un d}+2D_{\un c}F^{\un d\ov b}{}_{\ov d}G^{\ov c\un e\ov d}{}_{\un a}\big)+D_{\un c}F^{\un d\ov a}{}_{\ov c}\big(-G^{\ov b}{}_{\ov d\ov e\un a}G^{\ov c\ov d\ov e}{}_{\un b}%
-2G^{\ov b}{}_{\un a\ov d\un e}G^{\ov c\un e\ov d}{}_{\un b}+\tfrac{1}{8}G^{\ov b}{}_{\un e}{}^{\ov c}{}_{\un b}G_{\un a}{}^{\un e}\big)+G^{\ov a}{}_{\ov c\ov d\un b}\big(-D_{\un c}F_{\un a}{}^{\ov d}{}_{\ov e}G^{\ov b\ov c\ov e\un d}-D_{\un c}F^{\un d\ov b}{}_{\ov e}G^{\ov c\ov e\ov d}{}_{\un a}+D_{\un c}F^{\un d\ov d}{}_{\ov e}G^{\ov b\ov c\ov e}{}_{\un a}\big)+G^{\ov a}{}_{\un b}{}^{\ov b}{}_{\un e}\big(\tfrac{1}{8}F_{\un a\ov c\ov d}G_{\un c}{}^{\ov d\ov c\un e\un d}+\tfrac{1}{4}F^{\un d\un e}{}_{\un f}G_{\un c\un a}{}^{\un f}+\tfrac{1}{8}D_{\un c}F^{\un d\un e}{}_{\un f}G_{\un a}{}^{\un f}\big)+F^{\un d}{}_{\ov c\ov d}G^{\ov c\ov d}{}_{\ov e\un b}\{\tfrac{1}{4}G_{\un c}{}^{\ov b\ov a\ov e}{}_{\un a}+\tfrac{1}{4}G_{\un c}{}^{\ov e}{}_{\un a}{}^{\ov b\ov a}\}+F_{\ov c\un e\un f}G_{\un c}{}^{\ov b}{}_{\un a}{}^{\ov a\un e}\{-G^{\ov c}{}_{\un b}{}^{\un d\un f}-\tfrac{1}{2}\tilde G^{\ov c\un d}{}_{\un b}{}^{\un f}\}-F^{\ov b\un d}{}_{\un e}G_{\ov c\un b\ov d}{}^{\un e}G_{\un c}{}^{\ov a}{}_{\un a}{}^{\ov d\ov c}-F^{\un d\ov b}{}_{\ov c}G^{\ov c}{}_{\un a\ov d\un e}G_{\un c}{}^{\ov d\un e\ov a}{}_{\un b}+\tfrac{1}{8}F^{\un d}{}_{\un e\un f}G^{\ov a\un f\ov b}{}_{\un a}G_{\un c}{}^{\un e}{}_{\un b}\big]$\allowbreak\ 
$+G_{\ov a\un d\ov b\un e}\big[F_{\un b}{}^{\ov b}{}_{\ov c}\big(F^{\un d\un e}{}_{\un f}\{-G_{\un c}{}^{\ov c\ov a}{}_{\un a}{}^{\un f}+2G_{\un c}{}^{\ov c}{}_{\un a}{}^{\ov a\un f}\}+F_{\un a}{}^{\un e}{}_{\un f}G_{\un c}{}^{\ov c\ov a\un f\un d}+\tfrac{1}{2}D_{\un c}F^{\un d\ov a}{}_{\ov d}G^{\ov c}{}_{\un a}{}^{\ov d\un e}+D_{\un c}F^{\un d\un e}{}_{\un f}G^{\ov a\un f\ov c}{}_{\un a}\big)+D_{\un c}F_{\un a}{}^{\un d}{}_{\un f}\big(-\tfrac{1}{2}F_{\un b}{}^{\ov a\ov b}G^{\un e\un f}-\tfrac{1}{2}F_{\un b}{}^{\ov a}{}_{\ov c}G^{\ov b\un e\ov c\un f}+F_{\un b}{}^{\un e}{}_{\un g}G^{\ov a\un f\ov b\un g}+F^{\un e\un f}{}_{\un g}G^{\ov a}{}_{\un b}{}^{\ov b\un g}-F_{\ov c\un b}{}^{\un e}G^{\ov a\ov b\ov c\un f}\big)+G_{\un c\ov c\un a}{}^{\ov b\ov a}\big(-G^{\ov c}{}_{\un b}{}^{\un d\un e}-2G^{\ov c\un e}{}_{\un b}{}^{\un d}-\tfrac{1}{2}\tilde G^{\ov c}{}_{\un b}{}^{\un d\un e}-\tilde G^{\ov c\un d}{}_{\un b}{}^{\un e}\big)+F_{\ov c\un b}{}^{\un e}\big(F_{\un a}{}^{\un d}{}_{\un f}G_{\un c}{}^{\ov c\un f\ov b\ov a}+2D_{\un c}F^{\un d\ov b}{}_{\ov d}G^{\ov a\ov d\ov c}{}_{\un a}-D_{\un c}F_{\un f}{}^{\ov a\ov b}G^{\ov c\un f}{}_{\un a}{}^{\un d}\big)+F_{\un a}{}^{\un d\un e}\big(-\tfrac{1}{8}D_{\un c}F_{\un f}{}^{\ov a\ov b}G_{\un b}{}^{\un f}-D_{\un c}F_{\un f}{}^{\ov a}{}_{\ov c}G^{\ov b}{}_{\un b}{}^{\ov c\un f}\big)+F_{\un a}{}^{\un e}{}_{\un f}\big(D_{\un c}F^{\un d\ov a}{}_{\ov c}G^{\ov b}{}_{\un b}{}^{\ov c\un f}+D_{\un c}F^{\un d\un f}{}_{\un g}G^{\ov a\un g\ov b}{}_{\un b}\big)+G^{\ov a}{}_{\un b}{}^{\ov b}{}_{\un a}\big(\tfrac{3}{16}G_{\un c}{}^{\un d\un e}+\tfrac{5}{16}G_{\un c}{}^{\un e\un d}\big)+G^{\ov a}{}_{\un b\ov c\un a}\big(\tfrac{1}{2}G_{\un c}{}^{\ov c\un d\ov b\un e}-G_{\un c}{}^{\ov c\un e\ov b\un d}\big)+G^{\ov a}{}_{\un b\ov c}{}^{\un d}\big(-3G_{\un c}{}^{\ov b\ov c}{}_{\un a}{}^{\un e}%
+2G_{\un c}{}^{\ov b}{}_{\un a}{}^{\ov c\un e}\big)+G^{\ov a\un d}{}_{\ov c\un a}\big(\tfrac{3}{4}G_{\un c}{}^{\ov b\un e\ov c}{}_{\un b}-G_{\un c}{}^{\ov c\un e\ov b}{}_{\un b}\big)+G^{\ov a\un e\ov b}{}_{\un b}\big(-\tfrac{1}{2}G_{\un c\un a}{}^{\un d}-\tfrac{1}{4}G_{\un c}{}^{\un d}{}_{\un a}\big)+G^{\ov a\un e}{}_{\ov c\un a}\big(-G_{\un c}{}^{\ov b\un d\ov c}{}_{\un b}+G_{\un c}{}^{\ov c\un d\ov b}{}_{\un b}\big)+G^{\ov a}{}_{\un f\ov c\un a}\big(-2F_{\un b}{}^{\un d\un e}D_{\un c}F^{\un f\ov b\ov c}-F_{\un b}{}^{\un d\un f}D_{\un c}F^{\un e\ov b\ov c}\big)+G^{\ov b}{}_{\un a\ov c\un b}\big(-G_{\un c}{}^{\ov a\un e\ov c\un d}+\tfrac{1}{2}G_{\un c}{}^{\ov c\un e\ov a\un d}\big)+G^{\ov b\un d}{}_{\ov c\un b}\big(G_{\un c}{}^{\ov c\ov a}{}_{\un a}{}^{\un e}-2G_{\un c}{}^{\ov c}{}_{\un a}{}^{\ov a\un e}\big)+G_{\ov c\un a\un b}{}^{\un d}\big(-G_{\un c}{}^{\ov a\ov b\ov c\un e}-\tfrac{1}{2}G_{\un c}{}^{\ov c\un e\ov a\ov b}\big)+G_{\ov c\un b\un a}{}^{\un d}\big(-G_{\un c}{}^{\ov a\ov b\ov c\un e}-\tfrac{1}{2}G_{\un c}{}^{\ov c\un e\ov a\ov b}\big)+G_{\un c}{}^{\ov b\ov a}{}_{\ov c\un a}\big(-\tfrac{1}{2}\tilde G^{\ov c}{}_{\un b}{}^{\un d\un e}-\tilde G^{\ov c\un d}{}_{\un b}{}^{\un e}\big)+G_{\un b}{}^{\un d}\big(\tfrac{1}{2}G_{\un c}{}^{\ov b\ov a}{}_{\un a}{}^{\un e}-\tfrac{1}{2}G_{\un c}{}^{\ov b}{}_{\un a}{}^{\ov a\un e}\big)+\tfrac{1}{2}F_{\un b}{}^{\ov a\ov b}D_{\un c}F^{\un d}{}_{\ov c\ov d}G^{\ov c\un e\ov d}{}_{\un a}+F_{\un b}{}^{\un e}{}_{\un f}F^{\un d\un f}{}_{\un g}G_{\un c}{}^{\ov b}{}_{\un a}{}^{\ov a\un g}+\tfrac{1}{4}G^{\ov a}{}_{\un b}{}^{\ov b\un e}G_{\un c}{}^{\un d}{}_{\un a}-G^{\ov a}{}_{\un b\ov c}{}^{\un e}G_{\un c}{}^{\ov b\ov c}{}_{\un a}{}^{\un d}+\tfrac{1}{4}G^{\ov a\un d\ov b}{}_{\un a}G_{\un c}{}^{\un e}{}_{\un b}+\tfrac{1}{2}G^{\ov a\un d\ov b}{}_{\un b}G_{\un c\un a}{}^{\un e}%
+2G^{\ov a\un d}{}_{\ov c\un b}G_{\un c}{}^{\ov b\ov c}{}_{\un a}{}^{\un e}-\tfrac{1}{4}G^{\ov a\un e\ov b}{}_{\un a}G_{\un c}{}^{\un d}{}_{\un b}+2G^{\ov a\un e}{}_{\ov c\un b}G_{\un c}{}^{\ov b}{}_{\un a}{}^{\ov c\un d}+G^{\ov b}{}_{\un a\ov c}{}^{\un d}G_{\un c}{}^{\ov a\un e\ov c}{}_{\un b}+G^{\ov b}{}_{\un b\ov c\un a}G_{\un c}{}^{\ov c\ov a\un d\un e}-\tfrac{1}{4}G_{\un c}{}^{\ov a\un e\ov b}{}_{\un b}G_{\un a}{}^{\un d}+\tfrac{1}{2}G_{\un c}{}^{\ov b}{}_{\un a}{}^{\ov a\un d}G_{\un b}{}^{\un e}\big]$\allowbreak\ 
$+G_{\ov a\un a\ov b\un d}\big[F_{\ov c}{}^{\un d}{}_{\un e}\big(F_{\un b}{}^{\ov a}{}_{\ov d}\{\tfrac{1}{2}G_{\un c}{}^{\ov b\ov d\ov c\un e}+\tfrac{1}{2}G_{\un c}{}^{\ov c\un e\ov b\ov d}\}+F_{\un b}{}^{\ov b}{}_{\ov d}\{-G_{\un c}{}^{\ov a\ov d\ov c\un e}-G_{\un c}{}^{\ov c\un e\ov a\ov d}\}+\tfrac{1}{2}D_{\un c}F^{\un e\ov c}{}_{\ov d}G^{\ov a\ov b\ov d}{}_{\un b}\big)+G_{\un b\un e}\big(\tfrac{1}{4}G_{\un c}{}^{\ov b\ov a\un e\un d}-\tfrac{3}{4}G_{\un c}{}^{\ov a\un d\ov b\un e}+\tfrac{1}{4}G_{\un c}{}^{\ov a\un e\ov b\un d}-\tfrac{1}{4}G_{\un c}{}^{\ov b\un e\ov a\un d}\big)+G^{\ov b}{}_{\un b\ov c\un e}\big(-G_{\un c}{}^{\ov a\ov c\un e\un d}-2G_{\un c}{}^{\ov a\un d\ov c\un e}+G_{\un c}{}^{\ov a\un e\ov c\un d}\big)+G^{\ov b}{}_{\un e\ov c\un b}\big(G_{\un c}{}^{\ov c\ov a\un e\un d}+3G_{\un c}{}^{\ov a\un d\ov c\un e}+G_{\un c}{}^{\ov c\un e\ov a\un d}\big)+G_{\ov c\ov d}{}^{\ov b}{}_{\un b}\big(-\tfrac{1}{2}G_{\un c}{}^{\ov d\ov c\ov a\un d}-\tfrac{1}{2}G_{\un c}{}^{\ov a\un d\ov d\ov c}\big)+G^{\ov a}{}_{\un b\ov c\un e}\big(-G_{\un c}{}^{\ov b\un e\ov c\un d}+\tfrac{3}{4}G_{\un c}{}^{\ov c\un e\ov b\un d}\big)+G^{\ov a}{}_{\un e\ov c\un b}\big(G_{\un c}{}^{\ov b\un e\ov c\un d}-G_{\un c}{}^{\ov c\un e\ov b\un d}\big)+G_{\ov c\un b}{}^{\un d}{}_{\un e}\big(G_{\un c}{}^{\ov a\ov b\ov c\un e}+G_{\un c}{}^{\ov c\un e\ov a\ov b}\big)+G_{\ov c\un e\un b}{}^{\un d}\big(\tfrac{1}{2}G_{\un c}{}^{\ov a\ov b\ov c\un e}+\tfrac{1}{2}G_{\un c}{}^{\ov c\un e\ov a\ov b}\big)-\tfrac{1}{4}F_{\un b}{}^{\un d}{}_{\un e}D_{\un c}F_{\un f}{}^{\ov a\ov b}G^{\un e\un f}-\tfrac{1}{2}G^{\ov a}{}_{\un e}{}^{\ov b}{}_{\un b}G_{\un c}{}^{\un d\un e}-\tfrac{1}{2}G_{\un c}{}^{\ov a}{}_{\un e}{}^{\ov b}{}_{\un b}G^{\un d\un e}\big]$\allowbreak\ 
$+G_{\ov a\ov b\ov c\un d}\big[G^{\ov a\ov b}{}_{\ov d\un b}\big(-\tfrac{1}{2}G_{\un c}{}^{\ov c\ov d}{}_{\un a}{}^{\un d}+G_{\un c}{}^{\ov c}{}_{\un a}{}^{\ov d\un d}-\tfrac{1}{2}G_{\un c}{}^{\ov d}{}_{\un a}{}^{\ov c\un d}\big)+F_{\un b}{}^{\ov a}{}_{\ov d}\big(-D_{\un c}F_{\un a}{}^{\ov c}{}_{\ov e}G^{\ov b\ov d\ov e\un d}-\tfrac{1}{2}D_{\un c}F_{\un a}{}^{\un d}{}_{\un e}G^{\ov b\ov d\ov c\un e}\big)+F_{\ov d\un a\un e}F^{\ov d}{}_{\un b}{}^{\un d}\{-\tfrac{1}{2}G_{\un c}{}^{\ov b\ov a\ov c\un e}-\tfrac{1}{2}G_{\un c}{}^{\ov c\un e\ov b\ov a}\}+G^{\ov b}{}_{\un b\ov d\un a}\big(\tfrac{1}{2}G_{\un c}{}^{\ov d\ov a\ov c\un d}+\tfrac{1}{2}G_{\un c}{}^{\ov c\un d\ov d\ov a}\big)+G^{\ov c}{}_{\un a\ov d\un b}\big(\tfrac{1}{4}G_{\un c}{}^{\ov b\ov a\ov d\un d}+\tfrac{1}{4}G_{\un c}{}^{\ov d\un d\ov b\ov a}\big)+G^{\ov c}{}_{\un b\ov d\un a}\big(\tfrac{1}{4}G_{\un c}{}^{\ov b\ov a\ov d\un d}+\tfrac{1}{4}G_{\un c}{}^{\ov d\un d\ov b\ov a}\big)+G^{\ov c\un d}{}_{\ov d\un b}\big(\tfrac{1}{2}G_{\un c}{}^{\ov b\ov a\ov d}{}_{\un a}+\tfrac{1}{2}G_{\un c}{}^{\ov d}{}_{\un a}{}^{\ov b\ov a}\big)+G_{\un b}{}^{\un d}\big(\tfrac{1}{4}G_{\un c}{}^{\ov b\ov a\ov c}{}_{\un a}+\tfrac{1}{4}G_{\un c}{}^{\ov c}{}_{\un a}{}^{\ov b\ov a}\big)-\tfrac{1}{2}F_{\un b}{}^{\ov b}{}_{\ov d}D_{\un c}F^{\un d\ov c}{}_{\ov e}G^{\ov a\ov d\ov e}{}_{\un a}+\tfrac{1}{2}F_{\ov d\un b\un e}D_{\un c}F^{\ov d}{}_{\un a}{}^{\un d}G^{\ov a\ov b\ov c\un e}-\tfrac{1}{8}G^{\ov a\ov b\ov c}{}_{\un a}G_{\un c}{}^{\un d}{}_{\un b}-\tfrac{1}{4}G^{\ov a\ov b\ov c}{}_{\un b}G_{\un c\un a}{}^{\un d}-\tfrac{1}{2}G^{\ov a\ov b}{}_{\ov d}{}^{\un d}G_{\un c}{}^{\ov c}{}_{\un a}{}^{\ov d}{}_{\un b}+G^{\ov b}{}_{\ov d}{}^{\ov c\un d}G_{\un c}{}^{\ov d}{}_{\un a}{}^{\ov a}{}_{\un b}+G^{\ov c}{}_{\un b\un a\un e}G_{\un c}{}^{\ov b\un e\ov a\un d}%
+G^{\ov c\un d}{}_{\un a\un e}G_{\un c}{}^{\ov b\un e\ov a}{}_{\un b}-G^{\ov c\un d}{}_{\un b\un e}G_{\un c}{}^{\ov b}{}_{\un a}{}^{\ov a\un e}\big]$\allowbreak\ 
$+G_{\un d\un e}\big[F_{\ov a\un b}{}^{\un e}\big(F_{\un a\ov b\ov c}\{-\tfrac{1}{8}G_{\un c}{}^{\ov c\ov b\ov a\un d}-\tfrac{1}{8}G_{\un c}{}^{\ov a\un d\ov c\ov b}\}+D_{\un c}F_{\un f}{}^{\ov a}{}_{\ov b}\{\tfrac{1}{2}G^{\ov b}{}_{\un a}{}^{\un d\un f}+\tfrac{1}{4}G^{\ov b\un f}{}_{\un a}{}^{\un d}\}-\tfrac{1}{8}D_{\un c}F^{\un d}{}_{\ov b\ov c}G^{\ov b\ov c\ov a}{}_{\un a}\big)+F_{\ov a}{}^{\un e}{}_{\un f}\big(D_{\un c}F_{\un a}{}^{\un f}{}_{\un g}\{\tfrac{1}{4}G^{\ov a}{}_{\un b}{}^{\un d\un g}+\tfrac{1}{2}G^{\ov a\un g}{}_{\un b}{}^{\un d}\}+D_{\un c}F^{\un f\ov a}{}_{\ov b}\{-\tfrac{1}{4}G^{\ov b}{}_{\un a\un b}{}^{\un d}-\tfrac{1}{4}G^{\ov b}{}_{\un b\un a}{}^{\un d}\}+\tfrac{1}{4}D_{\un c}F_{\un a}{}^{\ov a}{}_{\ov b}\tilde G^{\ov b\un d}{}_{\un b}{}^{\un f}\big)+G_{\ov a\un b\ov b}{}^{\un e}\big(\tfrac{1}{2}G_{\un c}{}^{\ov b\ov a}{}_{\un a}{}^{\un d}+\tfrac{1}{2}G_{\un c}{}^{\ov a}{}_{\un a}{}^{\ov b\un d}-\tfrac{1}{2}G_{\un c}{}^{\ov b}{}_{\un a}{}^{\ov a\un d}\big)+G_{\ov a\un a\ov b\un b}\big(\tfrac{5}{16}G_{\un c}{}^{\ov a\un d\ov b\un e}+\tfrac{3}{16}G_{\un c}{}^{\ov b\un e\ov a\un d}\big)+\tfrac{1}{8}F_{\un b}{}^{\un e}{}_{\un f}D_{\un c}F_{\un a}{}^{\un d}{}_{\un g}G^{\un f\un g}+\tfrac{3}{64}G_{\un a}{}^{\un d}G_{\un c}{}^{\un e}{}_{\un b}+\tfrac{1}{8}G_{\un b}{}^{\un d}G_{\un c\un a}{}^{\un e}+\tfrac{5}{64}G_{\un b}{}^{\un e}G_{\un c}{}^{\un d}{}_{\un a}\big]$\allowbreak\ 
$+G_{\ov a\un b\ov b\un d}\big[G_{\un a\un e}\big(\tfrac{1}{4}G_{\un c}{}^{\ov b\ov a\un e\un d}+\tfrac{1}{4}G_{\un c}{}^{\ov a\un e\ov b\un d}-\tfrac{1}{4}G_{\un c}{}^{\ov b\un e\ov a\un d}\big)+G_{\ov c\un a}{}^{\un d}{}_{\un e}\big(-G_{\un c}{}^{\ov b\ov a\ov c\un e}-G_{\un c}{}^{\ov c\un e\ov b\ov a}\big)+G_{\ov c\un e\un a}{}^{\un d}\big(-\tfrac{1}{2}G_{\un c}{}^{\ov b\ov a\ov c\un e}-\tfrac{1}{2}G_{\un c}{}^{\ov c\un e\ov b\ov a}\big)-F_{\ov c}{}^{\un d}{}_{\un e}F^{\ov c\un e}{}_{\un f}G_{\un c}{}^{\ov b}{}_{\un a}{}^{\ov a\un f}+\tilde G_{\ov c}{}^{\un d}{}_{\un a\un e}G_{\un c}{}^{\ov c\un e\ov a\ov b}\big]$\allowbreak\ 
$+G_{\un c\un d\un e}\big[G_{\ov a\un f\un a}{}^{\un d}\big(-G^{\ov a}{}_{\un b}{}^{\un e\un f}-\tfrac{1}{2}G^{\ov a\un f}{}_{\un b}{}^{\un e}-\tfrac{1}{2}\tilde G^{\ov a\un e}{}_{\un b}{}^{\un f}\big)+\tilde G_{\ov a}{}^{\un d}{}_{\un a\un f}\big(-\tfrac{1}{2}G^{\ov a}{}_{\un b}{}^{\un e\un f}-\tfrac{1}{2}G^{\ov a\un f}{}_{\un b}{}^{\un e}\big)-\tfrac{1}{2}G_{\ov a\un b}{}^{\un d}{}_{\un f}G^{\ov a\un f}{}_{\un a}{}^{\un e}+\tfrac{5}{64}G_{\un a}{}^{\un d}G_{\un b}{}^{\un e}+\tfrac{3}{64}G_{\un a}{}^{\un e}G_{\un b}{}^{\un d}\big]$\allowbreak\ 
$+G_{\ov a\ov b\ov c\un b}\big[\tilde G^{\ov c}{}_{\un d\un a\un e}\big(-G_{\un c}{}^{\ov b\un d\ov a\un e}+G_{\un c}{}^{\ov b\un e\ov a\un d}\big)+\tfrac{1}{8}G_{\un c}{}^{\ov b\ov a\ov c}{}_{\un d}G_{\un a}{}^{\un d}\big]$\allowbreak\ 
$+G_{\ov a\ov b\ov c\un a}G_{\un b\un d}\big(\tfrac{1}{8}G_{\un c}{}^{\ov b\ov a\ov c\un d}+\tfrac{1}{8}G_{\un c}{}^{\ov c\un d\ov b\ov a}\big)$\allowbreak\ 
$+F_{\un b\ov a\ov b}F_{\ov c\un d\un e}\tilde G^{\ov c}{}_{\un f\un a}{}^{\un e}G_{\un c}{}^{\ov b\un f\ov a\un d}$
\end{flushleft}

\paragraph*{The contraction $g\,f^{\tilde\mu\tilde\nu\tilde\rho}\,\cE_{\tilde\mu\un a}\cE_{\tilde\nu\un b}\cE_{\tilde\rho\un c}$ (2907 terms).} $b^{-3}\,\big[g\,f^{\tilde\mu\tilde\nu\tilde\rho}\,\cE_{\tilde\mu\un a}\cE_{\tilde\nu\un b}\cE_{\tilde\rho\un c}\big]^{(7)}$ is the sum of the following terms, which is totally antisymmetric in $\un a$, $\un b$, $\un c$.

\medskip\noindent\textit{Terms with 3 fluxes and 4 derivatives (21 terms).}\nopagebreak
\begin{flushleft}\scriptsize
$D_{\ov a}D_{\ov b}F_{\un a\ov c\ov d}\big[-\tfrac{1}{2}F_{\un b}{}^{\ov a}{}_{\ov e}D^{\ov e}D^{\ov b}F_{\un c}{}^{\ov c\ov d}-\tfrac{1}{2}F_{\un b}{}^{\ov b}{}_{\ov e}D^{\ov a}D^{\ov e}F_{\un c}{}^{\ov c\ov d}+F_{\un b}{}^{\ov c}{}_{\ov e}D^{\ov a}D^{\ov b}F_{\un c}{}^{\ov d\ov e}+\tfrac{1}{2}F_{\un c}{}^{\ov a}{}_{\ov e}D^{\ov e}D^{\ov b}F_{\un b}{}^{\ov c\ov d}+\tfrac{1}{2}F_{\un c}{}^{\ov b}{}_{\ov e}D^{\ov a}D^{\ov e}F_{\un b}{}^{\ov c\ov d}-F_{\un c}{}^{\ov c}{}_{\ov e}D^{\ov a}D^{\ov b}F_{\un b}{}^{\ov d\ov e}-\tfrac{1}{2}D^{\ov a}F_{\un b}{}^{\ov b}{}_{\ov e}D^{\ov e}F_{\un c}{}^{\ov c\ov d}+D^{\ov a}F_{\un b}{}^{\ov c}{}_{\ov e}D^{\ov b}F_{\un c}{}^{\ov d\ov e}+\tfrac{1}{2}D^{\ov a}F_{\un c}{}^{\ov b}{}_{\ov e}D^{\ov e}F_{\un b}{}^{\ov c\ov d}-D^{\ov a}F_{\un c}{}^{\ov c}{}_{\ov e}D^{\ov b}F_{\un b}{}^{\ov d\ov e}\big]$\allowbreak\ 
$+D_{\ov a}F_{\un a\ov b\ov c}\big[D_{\ov d}F_{\un b}{}^{\ov b}{}_{\ov e}\big(D^{\ov a}D^{\ov d}F_{\un c}{}^{\ov c\ov e}+D^{\ov d}D^{\ov a}F_{\un c}{}^{\ov c\ov e}\big)+D_{\ov d}F_{\un c}{}^{\ov b}{}_{\ov e}\big(-D^{\ov a}D^{\ov d}F_{\un b}{}^{\ov c\ov e}-D^{\ov d}D^{\ov a}F_{\un b}{}^{\ov c\ov e}\big)+\tfrac{1}{2}D^{\ov b}F_{\un b\ov d\ov e}D^{\ov a}D^{\ov c}F_{\un c}{}^{\ov d\ov e}-\tfrac{1}{2}D^{\ov b}F_{\un c\ov d\ov e}D^{\ov a}D^{\ov c}F_{\un b}{}^{\ov d\ov e}-\tfrac{1}{2}D_{\ov d}F_{\un b}{}^{\ov a}{}_{\ov e}D^{\ov d}D^{\ov e}F_{\un c}{}^{\ov b\ov c}+\tfrac{1}{2}D_{\ov d}F_{\un c}{}^{\ov a}{}_{\ov e}D^{\ov d}D^{\ov e}F_{\un b}{}^{\ov b\ov c}\big]$\allowbreak\ 
$+F_{\un a\ov a\ov b}\big[\tfrac{1}{2}D^{\ov a}D_{\ov c}F_{\un b\ov d\ov e}D^{\ov b}D^{\ov c}F_{\un c}{}^{\ov d\ov e}+\tfrac{1}{2}D_{\ov c}D^{\ov a}F_{\un b\ov d\ov e}D^{\ov c}D^{\ov b}F_{\un c}{}^{\ov d\ov e}+D_{\ov c}D_{\ov d}F_{\un b}{}^{\ov a}{}_{\ov e}D^{\ov c}D^{\ov d}F_{\un c}{}^{\ov b\ov e}\big]$
\end{flushleft}

\medskip\noindent\textit{Terms with 4 fluxes and 3 derivatives (324 terms).}\nopagebreak
\begin{flushleft}\scriptsize
$D_{\ov a}F_{\un d\ov b\ov c}\big[D_{\un b}F^{\un d\ov c}{}_{\ov d}\big(-G^{\ov a\ov b}{}_{\un a}{}^{\ov d}{}_{\un c}+G^{\ov a\ov b}{}_{\un c}{}^{\ov d}{}_{\un a}+G^{\ov a\ov d}{}_{\un a}{}^{\ov b}{}_{\un c}-\tilde G^{\ov b\ov d}{}_{\un a}{}^{\ov a}{}_{\un c}+\tilde G^{\ov b\ov d}{}_{\un c}{}^{\ov a}{}_{\un a}\big)+D_{\un c}F^{\un d\ov c}{}_{\ov d}\big(G^{\ov a\ov b}{}_{\un a}{}^{\ov d}{}_{\un b}-G^{\ov a\ov b}{}_{\un b}{}^{\ov d}{}_{\un a}-G^{\ov a\ov d}{}_{\un a}{}^{\ov b}{}_{\un b}+\tilde G^{\ov b\ov d}{}_{\un a}{}^{\ov a}{}_{\un b}-\tilde G^{\ov b\ov d}{}_{\un b}{}^{\ov a}{}_{\un a}\big)+D^{\un d}F_{\un b}{}^{\ov c}{}_{\ov d}\big(2G^{\ov a\ov b}{}_{\un a}{}^{\ov d}{}_{\un c}-2G^{\ov a\ov b}{}_{\un c}{}^{\ov d}{}_{\un a}-2G^{\ov a\ov d}{}_{\un a}{}^{\ov b}{}_{\un c}+2\tilde G^{\ov b\ov d}{}_{\un a}{}^{\ov a}{}_{\un c}-2\tilde G^{\ov b\ov d}{}_{\un c}{}^{\ov a}{}_{\un a}\big)+D^{\un d}F_{\un c}{}^{\ov c}{}_{\ov d}\big(-2G^{\ov a\ov b}{}_{\un a}{}^{\ov d}{}_{\un b}+2G^{\ov a\ov b}{}_{\un b}{}^{\ov d}{}_{\un a}+2G^{\ov a\ov d}{}_{\un a}{}^{\ov b}{}_{\un b}-2\tilde G^{\ov b\ov d}{}_{\un a}{}^{\ov a}{}_{\un b}+2\tilde G^{\ov b\ov d}{}_{\un b}{}^{\ov a}{}_{\un a}\big)+D_{\un a}F^{\un d\ov c}{}_{\ov d}\big(-G^{\ov a\ov d}{}_{\un b}{}^{\ov b}{}_{\un c}+G^{\ov a\ov d}{}_{\un c}{}^{\ov b}{}_{\un b}+\tilde G^{\ov b\ov d}{}_{\un b}{}^{\ov a}{}_{\un c}-\tilde G^{\ov b\ov d}{}_{\un c}{}^{\ov a}{}_{\un b}\big)+D^{\un d}F_{\un a}{}^{\ov c}{}_{\ov d}\big(2G^{\ov a\ov d}{}_{\un b}{}^{\ov b}{}_{\un c}-2G^{\ov a\ov d}{}_{\un c}{}^{\ov b}{}_{\un b}-2\tilde G^{\ov b\ov d}{}_{\un b}{}^{\ov a}{}_{\un c}+2\tilde G^{\ov b\ov d}{}_{\un c}{}^{\ov a}{}_{\un b}\big)+D_{\ov d}F_{\un a}{}^{\ov b\ov c}\big(\tfrac{1}{4}G_{\un b}{}^{\ov a\un d\ov d}{}_{\un c}-\tfrac{1}{4}G_{\un c}{}^{\ov a\un d\ov d}{}_{\un b}%
-\tfrac{1}{2}G^{\un d\ov a}{}_{\un b}{}^{\ov d}{}_{\un c}+\tfrac{1}{2}G^{\un d\ov a}{}_{\un c}{}^{\ov d}{}_{\un b}\big)+D_{\un a}F^{\un d\ov a}{}_{\ov d}\big(-\tfrac{1}{2}G^{\ov d\ov c}{}_{\un b}{}^{\ov b}{}_{\un c}+\tfrac{1}{2}G^{\ov d\ov c}{}_{\un c}{}^{\ov b}{}_{\un b}\big)+D_{\un a}F^{\un d\ov b}{}_{\ov d}\big(-G^{\ov a\ov c}{}_{\un b}{}^{\ov d}{}_{\un c}+G^{\ov a\ov c}{}_{\un c}{}^{\ov d}{}_{\un b}\big)+D_{\un b}F^{\un d\ov a}{}_{\ov d}\big(\tfrac{1}{2}G^{\ov d\ov c}{}_{\un a}{}^{\ov b}{}_{\un c}+\tfrac{1}{4}\tilde G^{\ov b\ov c}{}_{\un c}{}^{\ov d}{}_{\un a}\big)+D_{\un c}F^{\un d\ov a}{}_{\ov d}\big(-\tfrac{1}{2}G^{\ov d\ov c}{}_{\un a}{}^{\ov b}{}_{\un b}-\tfrac{1}{4}\tilde G^{\ov b\ov c}{}_{\un b}{}^{\ov d}{}_{\un a}\big)+D^{\un d}F_{\un a}{}^{\ov a}{}_{\ov d}\big(G^{\ov d\ov c}{}_{\un b}{}^{\ov b}{}_{\un c}-G^{\ov d\ov c}{}_{\un c}{}^{\ov b}{}_{\un b}\big)+D^{\un d}F_{\un a}{}^{\ov b}{}_{\ov d}\big(2G^{\ov a\ov c}{}_{\un b}{}^{\ov d}{}_{\un c}-2G^{\ov a\ov c}{}_{\un c}{}^{\ov d}{}_{\un b}\big)+D^{\un d}F_{\un b}{}^{\ov a}{}_{\ov d}\big(-G^{\ov d\ov c}{}_{\un a}{}^{\ov b}{}_{\un c}-\tfrac{1}{2}\tilde G^{\ov b\ov c}{}_{\un c}{}^{\ov d}{}_{\un a}\big)+D^{\un d}F_{\un c}{}^{\ov a}{}_{\ov d}\big(G^{\ov d\ov c}{}_{\un a}{}^{\ov b}{}_{\un b}+\tfrac{1}{2}\tilde G^{\ov b\ov c}{}_{\un b}{}^{\ov d}{}_{\un a}\big)+D_{\ov d}F_{\un b}{}^{\ov b\ov c}\big(-\tfrac{1}{4}G_{\un a}{}^{\ov a\un d\ov d}{}_{\un c}+\tfrac{1}{2}G^{\un d\ov a}{}_{\un a}{}^{\ov d}{}_{\un c}\big)+D_{\ov d}F_{\un c}{}^{\ov b\ov c}\big(\tfrac{1}{4}G_{\un a}{}^{\ov a\un d\ov d}{}_{\un b}-\tfrac{1}{2}G^{\un d\ov a}{}_{\un a}{}^{\ov d}{}_{\un b}\big)+D^{\ov a}D_{\ov d}F_{\un a}{}^{\ov b\ov c}\big(\tfrac{1}{2}G^{\ov d}{}_{\un b\un c}{}^{\un d}-\tfrac{1}{2}G^{\ov d}{}_{\un c\un b}{}^{\un d}\big)+D^{\ov a}D_{\ov d}F_{\un b}{}^{\ov b\ov c}\big(-\tfrac{1}{2}G^{\ov d}{}_{\un a\un c}{}^{\un d}%
+\tfrac{1}{2}G^{\ov d}{}_{\un c\un a}{}^{\un d}\big)+D^{\ov a}D_{\ov d}F_{\un c}{}^{\ov b\ov c}\big(\tfrac{1}{2}G^{\ov d}{}_{\un a\un b}{}^{\un d}-\tfrac{1}{2}G^{\ov d}{}_{\un b\un a}{}^{\un d}\big)+D_{\un a}D_{\ov d}F^{\un d\ov b\ov c}\big(-\tfrac{1}{4}G^{\ov a}{}_{\un b}{}^{\ov d}{}_{\un c}+\tfrac{1}{4}G^{\ov a}{}_{\un c}{}^{\ov d}{}_{\un b}\big)+D_{\un b}D^{\ov a}F^{\un d\ov c}{}_{\ov d}\big(-\tfrac{1}{2}G^{\ov b}{}_{\un a}{}^{\ov d}{}_{\un c}+\tfrac{1}{2}G^{\ov b}{}_{\un c}{}^{\ov d}{}_{\un a}\big)+D_{\un b}D_{\ov d}F^{\un d\ov b\ov c}\big(\tfrac{1}{4}G^{\ov a}{}_{\un a}{}^{\ov d}{}_{\un c}-\tfrac{1}{4}G^{\ov a}{}_{\un c}{}^{\ov d}{}_{\un a}\big)+D_{\un c}D^{\ov a}F^{\un d\ov c}{}_{\ov d}\big(\tfrac{1}{2}G^{\ov b}{}_{\un a}{}^{\ov d}{}_{\un b}-\tfrac{1}{2}G^{\ov b}{}_{\un b}{}^{\ov d}{}_{\un a}\big)+D_{\un c}D_{\ov d}F^{\un d\ov b\ov c}\big(-\tfrac{1}{4}G^{\ov a}{}_{\un a}{}^{\ov d}{}_{\un b}+\tfrac{1}{4}G^{\ov a}{}_{\un b}{}^{\ov d}{}_{\un a}\big)+D^{\un d}D^{\ov a}F_{\un b}{}^{\ov c}{}_{\ov d}\big(G^{\ov b}{}_{\un a}{}^{\ov d}{}_{\un c}-G^{\ov b}{}_{\un c}{}^{\ov d}{}_{\un a}\big)+D^{\un d}D^{\ov a}F_{\un c}{}^{\ov c}{}_{\ov d}\big(-G^{\ov b}{}_{\un a}{}^{\ov d}{}_{\un b}+G^{\ov b}{}_{\un b}{}^{\ov d}{}_{\un a}\big)+D^{\un d}D_{\ov d}F_{\un a}{}^{\ov b\ov c}\big(\tfrac{1}{2}G^{\ov a}{}_{\un b}{}^{\ov d}{}_{\un c}-\tfrac{1}{2}G^{\ov a}{}_{\un c}{}^{\ov d}{}_{\un b}\big)+D^{\un d}D_{\ov d}F_{\un b}{}^{\ov b\ov c}\big(-\tfrac{1}{2}G^{\ov a}{}_{\un a}{}^{\ov d}{}_{\un c}+\tfrac{1}{2}G^{\ov a}{}_{\un c}{}^{\ov d}{}_{\un a}\big)+D^{\un d}D_{\ov d}F_{\un c}{}^{\ov b\ov c}\big(\tfrac{1}{2}G^{\ov a}{}_{\un a}{}^{\ov d}{}_{\un b}-\tfrac{1}{2}G^{\ov a}{}_{\un b}{}^{\ov d}{}_{\un a}\big)+D_{\ov d}D^{\ov a}F_{\un a}{}^{\ov b\ov c}\big(\tfrac{1}{2}G^{\ov d}{}_{\un b\un c}{}^{\un d}%
-\tfrac{1}{2}G^{\ov d}{}_{\un c\un b}{}^{\un d}\big)+D_{\ov d}D^{\ov a}F_{\un b}{}^{\ov b\ov c}\big(-\tfrac{1}{2}G^{\ov d}{}_{\un a\un c}{}^{\un d}+\tfrac{1}{2}G^{\ov d}{}_{\un c\un a}{}^{\un d}\big)+D_{\ov d}D^{\ov a}F_{\un c}{}^{\ov b\ov c}\big(\tfrac{1}{2}G^{\ov d}{}_{\un a\un b}{}^{\un d}-\tfrac{1}{2}G^{\ov d}{}_{\un b\un a}{}^{\un d}\big)+G^{\ov b}{}_{\un b\ov d\un c}\big(\tfrac{1}{2}D_{\un a}D^{\ov a}F^{\un d\ov c\ov d}-D^{\un d}D^{\ov a}F_{\un a}{}^{\ov c\ov d}\big)+G^{\ov c}{}_{\un c\ov d\un b}\big(\tfrac{1}{2}D_{\un a}D^{\ov a}F^{\un d\ov b\ov d}-D^{\un d}D^{\ov a}F_{\un a}{}^{\ov b\ov d}\big)\big]$\allowbreak\ 
$+F_{\un d\ov a\ov b}\big[F_{\un a\ov c\ov d}\big(-\tfrac{1}{2}D^{\ov c}F_{\ov e\un b}{}^{\un d}D^{\ov d}D^{\ov e}F_{\un c}{}^{\ov a\ov b}-\tfrac{1}{2}D^{\ov d}F_{\ov e\un c}{}^{\un d}D^{\ov c}D^{\ov e}F_{\un b}{}^{\ov a\ov b}-\tfrac{1}{2}D_{\ov e}F^{\ov c}{}_{\un b}{}^{\un d}D^{\ov e}D^{\ov d}F_{\un c}{}^{\ov a\ov b}-\tfrac{1}{2}D_{\ov e}F^{\ov d}{}_{\un c}{}^{\un d}D^{\ov e}D^{\ov c}F_{\un b}{}^{\ov a\ov b}\big)+F_{\un b\ov c\ov d}\big(\tfrac{1}{2}D^{\ov c}F_{\ov e\un a}{}^{\un d}D^{\ov d}D^{\ov e}F_{\un c}{}^{\ov a\ov b}+\tfrac{1}{2}D^{\ov d}F_{\ov e\un c}{}^{\un d}D^{\ov c}D^{\ov e}F_{\un a}{}^{\ov a\ov b}+\tfrac{1}{2}D_{\ov e}F^{\ov c}{}_{\un a}{}^{\un d}D^{\ov e}D^{\ov d}F_{\un c}{}^{\ov a\ov b}+\tfrac{1}{2}D_{\ov e}F^{\ov d}{}_{\un c}{}^{\un d}D^{\ov e}D^{\ov c}F_{\un a}{}^{\ov a\ov b}\big)+F_{\un c\ov c\ov d}\big(-\tfrac{1}{2}D^{\ov c}F_{\ov e\un a}{}^{\un d}D^{\ov d}D^{\ov e}F_{\un b}{}^{\ov a\ov b}-\tfrac{1}{2}D^{\ov d}F_{\ov e\un b}{}^{\un d}D^{\ov c}D^{\ov e}F_{\un a}{}^{\ov a\ov b}-\tfrac{1}{2}D_{\ov e}F^{\ov c}{}_{\un a}{}^{\un d}D^{\ov e}D^{\ov d}F_{\un b}{}^{\ov a\ov b}-\tfrac{1}{2}D_{\ov e}F^{\ov d}{}_{\un b}{}^{\un d}D^{\ov e}D^{\ov c}F_{\un a}{}^{\ov a\ov b}\big)+D_{\ov c}D_{\un b}F^{\un d\ov b}{}_{\ov d}\big(\tfrac{1}{2}G^{\ov c\ov a}{}_{\un c}{}^{\ov d}{}_{\un a}+\tfrac{1}{2}G^{\ov c\ov d}{}_{\un a}{}^{\ov a}{}_{\un c}-\tfrac{1}{2}\tilde G^{\ov a\ov d}{}_{\un a}{}^{\ov c}{}_{\un c}+\tfrac{1}{2}\tilde G^{\ov a\ov d}{}_{\un c}{}^{\ov c}{}_{\un a}\big)+D_{\ov c}D_{\un c}F^{\un d\ov b}{}_{\ov d}\big(-\tfrac{1}{2}G^{\ov c\ov a}{}_{\un b}{}^{\ov d}{}_{\un a}-\tfrac{1}{2}G^{\ov c\ov d}{}_{\un a}{}^{\ov a}{}_{\un b}+\tfrac{1}{2}\tilde G^{\ov a\ov d}{}_{\un a}{}^{\ov c}{}_{\un b}-\tfrac{1}{2}\tilde G^{\ov a\ov d}{}_{\un b}{}^{\ov c}{}_{\un a}\big)+D_{\ov c}D^{\un d}F_{\un b}{}^{\ov b}{}_{\ov d}\big(-G^{\ov c\ov a}{}_{\un c}{}^{\ov d}{}_{\un a}%
-G^{\ov c\ov d}{}_{\un a}{}^{\ov a}{}_{\un c}+\tilde G^{\ov a\ov d}{}_{\un a}{}^{\ov c}{}_{\un c}-\tilde G^{\ov a\ov d}{}_{\un c}{}^{\ov c}{}_{\un a}\big)+D_{\ov c}D^{\un d}F_{\un c}{}^{\ov b}{}_{\ov d}\big(G^{\ov c\ov a}{}_{\un b}{}^{\ov d}{}_{\un a}+G^{\ov c\ov d}{}_{\un a}{}^{\ov a}{}_{\un b}-\tilde G^{\ov a\ov d}{}_{\un a}{}^{\ov c}{}_{\un b}+\tilde G^{\ov a\ov d}{}_{\un b}{}^{\ov c}{}_{\un a}\big)+G_{\ov c}{}^{\ov b}{}_{\un b\ov d\un c}\big(-\tfrac{1}{2}D^{\ov c}D_{\un a}F^{\un d\ov a\ov d}+D^{\ov c}D^{\un d}F_{\un a}{}^{\ov a\ov d}-\tfrac{1}{2}D_{\un a}D^{\ov c}F^{\un d\ov a\ov d}+D^{\un d}D^{\ov c}F_{\un a}{}^{\ov a\ov d}\big)+G_{\ov c}{}^{\ov b}{}_{\un c\ov d\un b}\big(\tfrac{1}{2}D^{\ov c}D_{\un a}F^{\un d\ov a\ov d}-D^{\ov c}D^{\un d}F_{\un a}{}^{\ov a\ov d}+\tfrac{1}{2}D_{\un a}D^{\ov c}F^{\un d\ov a\ov d}-D^{\un d}D^{\ov c}F_{\un a}{}^{\ov a\ov d}\big)+\tilde G^{\ov a}{}_{\ov c\un b\ov d\un c}\big(\tfrac{1}{2}D^{\ov d}D_{\un a}F^{\un d\ov b\ov c}-D^{\ov d}D^{\un d}F_{\un a}{}^{\ov b\ov c}+\tfrac{1}{2}D_{\un a}D^{\ov d}F^{\un d\ov b\ov c}-D^{\un d}D^{\ov d}F_{\un a}{}^{\ov b\ov c}\big)+\tilde G^{\ov a}{}_{\ov c\un c\ov d\un b}\big(-\tfrac{1}{2}D^{\ov d}D_{\un a}F^{\un d\ov b\ov c}+D^{\ov d}D^{\un d}F_{\un a}{}^{\ov b\ov c}-\tfrac{1}{2}D_{\un a}D^{\ov d}F^{\un d\ov b\ov c}+D^{\un d}D^{\ov d}F_{\un a}{}^{\ov b\ov c}\big)+D_{\un b}D_{\ov c}F^{\un d\ov b}{}_{\ov d}\big(\tfrac{1}{2}G^{\ov c\ov a}{}_{\un c}{}^{\ov d}{}_{\un a}+\tfrac{1}{2}G^{\ov c\ov d}{}_{\un a}{}^{\ov a}{}_{\un c}-\tfrac{1}{2}\tilde G^{\ov a\ov d}{}_{\un a}{}^{\ov c}{}_{\un c}\big)+D_{\un c}D_{\ov c}F^{\un d\ov b}{}_{\ov d}\big(-\tfrac{1}{2}G^{\ov c\ov a}{}_{\un b}{}^{\ov d}{}_{\un a}-\tfrac{1}{2}G^{\ov c\ov d}{}_{\un a}{}^{\ov a}{}_{\un b}+\tfrac{1}{2}\tilde G^{\ov a\ov d}{}_{\un a}{}^{\ov c}{}_{\un b}\big)%
+D^{\un d}D_{\ov c}F_{\un b}{}^{\ov b}{}_{\ov d}\big(-G^{\ov c\ov a}{}_{\un c}{}^{\ov d}{}_{\un a}-G^{\ov c\ov d}{}_{\un a}{}^{\ov a}{}_{\un c}+\tilde G^{\ov a\ov d}{}_{\un a}{}^{\ov c}{}_{\un c}\big)+D^{\un d}D_{\ov c}F_{\un c}{}^{\ov b}{}_{\ov d}\big(G^{\ov c\ov a}{}_{\un b}{}^{\ov d}{}_{\un a}+G^{\ov c\ov d}{}_{\un a}{}^{\ov a}{}_{\un b}-\tilde G^{\ov a\ov d}{}_{\un a}{}^{\ov c}{}_{\un b}\big)+\tilde G^{\ov b}{}_{\ov c\un b\ov d\un a}\big(\tfrac{1}{2}D_{\un c}D^{\ov d}F^{\un d\ov a\ov c}-D^{\un d}D^{\ov d}F_{\un c}{}^{\ov a\ov c}\big)+\tilde G^{\ov b}{}_{\ov c\un c\ov d\un a}\big(-\tfrac{1}{2}D_{\un b}D^{\ov d}F^{\un d\ov a\ov c}+D^{\un d}D^{\ov d}F_{\un b}{}^{\ov a\ov c}\big)\big]$\allowbreak\ 
$+D_{\ov a}F_{\un b\ov b\ov c}\big[G^{\ov b}{}_{\un c\ov d\un d}\big(-\tfrac{1}{2}D^{\ov a}D_{\un a}F^{\un d\ov c\ov d}+D^{\ov a}D^{\un d}F_{\un a}{}^{\ov c\ov d}-\tfrac{1}{2}D_{\un a}D^{\ov a}F^{\un d\ov c\ov d}+D^{\un d}D^{\ov a}F_{\un a}{}^{\ov c\ov d}\big)+D^{\ov b}F_{\un a\ov d\ov e}\big(\tfrac{1}{2}G^{\ov a\ov d\ov e\ov c}{}_{\un c}+\tfrac{1}{2}G^{\ov c\ov d\ov e\ov a}{}_{\un c}\big)+D^{\ov c}F_{\un c\ov d\ov e}\big(\tfrac{1}{2}G^{\ov a\ov d\ov e\ov b}{}_{\un a}+\tfrac{1}{2}G^{\ov b\ov d\ov e\ov a}{}_{\un a}\big)+D_{\un c}F_{\un d}{}^{\ov a}{}_{\ov d}\big(-\tfrac{1}{2}G^{\ov d\ov b\un d\ov c}{}_{\un a}+\tfrac{1}{4}\tilde G^{\ov b\ov c}{}_{\un a}{}^{\ov d\un d}\big)+D_{\un c}F_{\un d}{}^{\ov b}{}_{\ov d}\big(-G^{\ov a\ov c}{}_{\un a}{}^{\ov d\un d}-G^{\ov a\ov d\un d\ov c}{}_{\un a}\big)+D_{\un d}F_{\un c}{}^{\ov a}{}_{\ov d}\big(G^{\ov d\ov b\un d\ov c}{}_{\un a}-\tfrac{1}{2}\tilde G^{\ov b\ov c}{}_{\un a}{}^{\ov d\un d}\big)+D_{\un d}F_{\un c}{}^{\ov b}{}_{\ov d}\big(2G^{\ov a\ov c}{}_{\un a}{}^{\ov d\un d}+2G^{\ov a\ov d\un d\ov c}{}_{\un a}\big)+D_{\ov d}F_{\un a}{}^{\ov a}{}_{\ov e}\big(-\tfrac{1}{2}G^{\ov d\ov b\ov c\ov e}{}_{\un c}-\tfrac{1}{2}G^{\ov e\ov b\ov c\ov d}{}_{\un c}\big)+D_{\ov d}F_{\un a}{}^{\ov b}{}_{\ov e}\big(2G^{\ov a\ov c\ov e\ov d}{}_{\un c}+2G^{\ov d\ov c\ov e\ov a}{}_{\un c}\big)+D_{\ov d}F_{\un c}{}^{\ov a}{}_{\ov e}\big(\tfrac{1}{2}G^{\ov d\ov b\ov c\ov e}{}_{\un a}+\tfrac{1}{2}G^{\ov e\ov b\ov c\ov d}{}_{\un a}\big)+G^{\ov b}{}_{\ov d\ov e\un a}\big(D^{\ov a}D^{\ov e}F_{\un c}{}^{\ov c\ov d}+D^{\ov e}D^{\ov a}F_{\un c}{}^{\ov c\ov d}\big)+G^{\ov a\ov c}{}_{\un c\ov d\un d}\big(D_{\un a}F^{\un d\ov b\ov d}-2D^{\un d}F_{\un a}{}^{\ov b\ov d}\big)+G_{\ov d}{}^{\ov b}{}_{\un a}{}^{\ov c}{}_{\un d}\big(D^{\ov a}F^{\ov d}{}_{\un c}{}^{\un d}%
+D^{\ov d}F^{\ov a}{}_{\un c}{}^{\un d}\big)+\tilde G^{\ov b\ov c}{}_{\un c\ov d\un d}\big(-\tfrac{1}{4}D_{\un a}F^{\un d\ov a\ov d}+\tfrac{1}{2}D^{\un d}F_{\un a}{}^{\ov a\ov d}\big)+G^{\ov a}{}_{\un a\ov d\un d}\big(-\tfrac{1}{4}D_{\un c}D^{\ov d}F^{\un d\ov b\ov c}+\tfrac{1}{2}D^{\un d}D^{\ov d}F_{\un c}{}^{\ov b\ov c}\big)+G^{\ov a}{}_{\un c\ov d\un d}\big(\tfrac{1}{4}D_{\un a}D^{\ov d}F^{\un d\ov b\ov c}-\tfrac{1}{2}D^{\un d}D^{\ov d}F_{\un a}{}^{\ov b\ov c}\big)+G^{\ov b}{}_{\un a\ov d\un d}\big(\tfrac{1}{2}D_{\un c}D^{\ov a}F^{\un d\ov c\ov d}-D^{\un d}D^{\ov a}F_{\un c}{}^{\ov c\ov d}\big)+G^{\ov c}{}_{\un a\ov d\un d}\big(-\tfrac{1}{2}D^{\ov a}D_{\un c}F^{\un d\ov b\ov d}+D^{\ov a}D^{\un d}F_{\un c}{}^{\ov b\ov d}\big)+G^{\ov a}{}_{\un a\un d}\big(-\tfrac{1}{8}D_{\un c}F^{\un d\ov b\ov c}+\tfrac{1}{4}D^{\un d}F_{\un c}{}^{\ov b\ov c}\big)+G^{\ov a}{}_{\un c\un d}\big(\tfrac{1}{8}D_{\un a}F^{\un d\ov b\ov c}-\tfrac{1}{4}D^{\un d}F_{\un a}{}^{\ov b\ov c}\big)+\tfrac{1}{2}D^{\ov a}F^{\ov b}{}_{\un a\un d}G^{\ov c}{}_{\un c}{}^{\un d}+\tfrac{1}{2}D^{\ov a}F^{\ov c}{}_{\un c\un d}G^{\ov b}{}_{\un a}{}^{\un d}-D_{\ov d}F^{\ov a}{}_{\un a\un d}G^{\ov d\ov b}{}_{\un c}{}^{\ov c\un d}+2D_{\ov d}F_{\un c}{}^{\ov b}{}_{\ov e}G^{\ov d\ov e\ov c\ov a}{}_{\un a}+2D_{\ov d}F_{\un c}{}^{\ov c}{}_{\ov e}G^{\ov a\ov b\ov e\ov d}{}_{\un a}+\tfrac{1}{2}D^{\ov a}D^{\ov b}F_{\un a\ov d\ov e}G^{\ov d\ov e\ov c}{}_{\un c}+\tfrac{1}{2}D^{\ov a}D^{\ov c}F_{\un c\ov d\ov e}G^{\ov d\ov e\ov b}{}_{\un a}-D_{\ov d}D^{\ov a}F_{\un a}{}^{\ov c}{}_{\ov e}G^{\ov b\ov e\ov d}{}_{\un c}+\tfrac{1}{2}D_{\ov d}D_{\ov e}F_{\un a}{}^{\ov b\ov c}G^{\ov a\ov e\ov d}{}_{\un c}-\tfrac{1}{2}D_{\ov d}D_{\ov e}F_{\un c}{}^{\ov b\ov c}G^{\ov a\ov e\ov d}{}_{\un a}\big]$\allowbreak\ 
$+D_{\ov a}F_{\un c\ov b\ov c}\big[G^{\ov b}{}_{\un b\ov d\un d}\big(\tfrac{1}{2}D^{\ov a}D_{\un a}F^{\un d\ov c\ov d}-D^{\ov a}D^{\un d}F_{\un a}{}^{\ov c\ov d}+\tfrac{1}{2}D_{\un a}D^{\ov a}F^{\un d\ov c\ov d}-D^{\un d}D^{\ov a}F_{\un a}{}^{\ov c\ov d}\big)+D^{\ov b}F_{\un a\ov d\ov e}\big(-\tfrac{1}{2}G^{\ov a\ov d\ov e\ov c}{}_{\un b}-\tfrac{1}{2}G^{\ov c\ov d\ov e\ov a}{}_{\un b}\big)+D_{\un b}F_{\un d}{}^{\ov a}{}_{\ov d}\big(\tfrac{1}{2}G^{\ov d\ov b\un d\ov c}{}_{\un a}-\tfrac{1}{4}\tilde G^{\ov b\ov c}{}_{\un a}{}^{\ov d\un d}\big)+D_{\un b}F_{\un d}{}^{\ov b}{}_{\ov d}\big(G^{\ov a\ov c}{}_{\un a}{}^{\ov d\un d}+G^{\ov a\ov d\un d\ov c}{}_{\un a}\big)+D_{\un d}F_{\un b}{}^{\ov a}{}_{\ov d}\big(-G^{\ov d\ov b\un d\ov c}{}_{\un a}+\tfrac{1}{2}\tilde G^{\ov b\ov c}{}_{\un a}{}^{\ov d\un d}\big)+D_{\un d}F_{\un b}{}^{\ov b}{}_{\ov d}\big(-2G^{\ov a\ov c}{}_{\un a}{}^{\ov d\un d}-2G^{\ov a\ov d\un d\ov c}{}_{\un a}\big)+D_{\ov d}F_{\un a}{}^{\ov a}{}_{\ov e}\big(\tfrac{1}{2}G^{\ov d\ov b\ov c\ov e}{}_{\un b}+\tfrac{1}{2}G^{\ov e\ov b\ov c\ov d}{}_{\un b}\big)+D_{\ov d}F_{\un a}{}^{\ov b}{}_{\ov e}\big(-2G^{\ov a\ov c\ov e\ov d}{}_{\un b}-2G^{\ov d\ov c\ov e\ov a}{}_{\un b}\big)+G^{\ov b}{}_{\ov d\ov e\un a}\big(-D^{\ov a}D^{\ov e}F_{\un b}{}^{\ov c\ov d}-D^{\ov e}D^{\ov a}F_{\un b}{}^{\ov c\ov d}\big)+G^{\ov a\ov b}{}_{\un b\ov d\un d}\big(D_{\un a}F^{\un d\ov c\ov d}-2D^{\un d}F_{\un a}{}^{\ov c\ov d}\big)+G_{\ov d}{}^{\ov b}{}_{\un a}{}^{\ov c}{}_{\un d}\big(-D^{\ov a}F^{\ov d}{}_{\un b}{}^{\un d}-D^{\ov d}F^{\ov a}{}_{\un b}{}^{\un d}\big)+\tilde G^{\ov b\ov c}{}_{\un b\ov d\un d}\big(\tfrac{1}{4}D_{\un a}F^{\un d\ov a\ov d}-\tfrac{1}{2}D^{\un d}F_{\un a}{}^{\ov a\ov d}\big)+G^{\ov a}{}_{\un a\ov d\un d}\big(\tfrac{1}{4}D_{\un b}D^{\ov d}F^{\un d\ov b\ov c}-\tfrac{1}{2}D^{\un d}D^{\ov d}F_{\un b}{}^{\ov b\ov c}\big)%
+G^{\ov a}{}_{\un b\ov d\un d}\big(-\tfrac{1}{4}D_{\un a}D^{\ov d}F^{\un d\ov b\ov c}+\tfrac{1}{2}D^{\un d}D^{\ov d}F_{\un a}{}^{\ov b\ov c}\big)+G^{\ov b}{}_{\un a\ov d\un d}\big(-\tfrac{1}{2}D_{\un b}D^{\ov a}F^{\un d\ov c\ov d}+D^{\un d}D^{\ov a}F_{\un b}{}^{\ov c\ov d}\big)+G^{\ov c}{}_{\un a\ov d\un d}\big(\tfrac{1}{2}D^{\ov a}D_{\un b}F^{\un d\ov b\ov d}-D^{\ov a}D^{\un d}F_{\un b}{}^{\ov b\ov d}\big)+G^{\ov a}{}_{\un a\un d}\big(\tfrac{1}{8}D_{\un b}F^{\un d\ov b\ov c}-\tfrac{1}{4}D^{\un d}F_{\un b}{}^{\ov b\ov c}\big)+G^{\ov a}{}_{\un b\un d}\big(-\tfrac{1}{8}D_{\un a}F^{\un d\ov b\ov c}+\tfrac{1}{4}D^{\un d}F_{\un a}{}^{\ov b\ov c}\big)-\tfrac{1}{2}D^{\ov a}F^{\ov b}{}_{\un a\un d}G^{\ov c}{}_{\un b}{}^{\un d}-\tfrac{1}{2}D^{\ov a}F^{\ov c}{}_{\un b\un d}G^{\ov b}{}_{\un a}{}^{\un d}+D_{\ov d}F^{\ov a}{}_{\un a\un d}G^{\ov d\ov b}{}_{\un b}{}^{\ov c\un d}-\tfrac{1}{2}D^{\ov a}D^{\ov b}F_{\un a\ov d\ov e}G^{\ov d\ov e\ov c}{}_{\un b}-\tfrac{1}{2}D^{\ov a}D^{\ov c}F_{\un b\ov d\ov e}G^{\ov d\ov e\ov b}{}_{\un a}+D_{\ov d}D^{\ov a}F_{\un a}{}^{\ov c}{}_{\ov e}G^{\ov b\ov e\ov d}{}_{\un b}-\tfrac{1}{2}D_{\ov d}D_{\ov e}F_{\un a}{}^{\ov b\ov c}G^{\ov a\ov e\ov d}{}_{\un b}+\tfrac{1}{2}D_{\ov d}D_{\ov e}F_{\un b}{}^{\ov b\ov c}G^{\ov a\ov e\ov d}{}_{\un a}\big]$\allowbreak\ 
$+D_{\ov a}F_{\un a\ov b\ov c}\big[G^{\ov a\ov b}{}_{\un b\ov d\un d}\big(-D_{\un c}F^{\un d\ov c\ov d}+2D^{\un d}F_{\un c}{}^{\ov c\ov d}\big)+G^{\ov a\ov b}{}_{\un c\ov d\un d}\big(D_{\un b}F^{\un d\ov c\ov d}-2D^{\un d}F_{\un b}{}^{\ov c\ov d}\big)+\tilde G^{\ov b\ov c}{}_{\un b\ov d\un d}\big(-\tfrac{1}{4}D_{\un c}F^{\un d\ov a\ov d}+\tfrac{1}{2}D^{\un d}F_{\un c}{}^{\ov a\ov d}\big)+\tilde G^{\ov b\ov c}{}_{\un c\ov d\un d}\big(\tfrac{1}{4}D_{\un b}F^{\un d\ov a\ov d}-\tfrac{1}{2}D^{\un d}F_{\un b}{}^{\ov a\ov d}\big)+G^{\ov a}{}_{\un b\ov d\un d}\big(\tfrac{1}{4}D_{\un c}D^{\ov d}F^{\un d\ov b\ov c}-\tfrac{1}{2}D^{\un d}D^{\ov d}F_{\un c}{}^{\ov b\ov c}\big)+G^{\ov a}{}_{\un c\ov d\un d}\big(-\tfrac{1}{4}D_{\un b}D^{\ov d}F^{\un d\ov b\ov c}+\tfrac{1}{2}D^{\un d}D^{\ov d}F_{\un b}{}^{\ov b\ov c}\big)+G^{\ov a}{}_{\un b\un d}\big(\tfrac{1}{8}D_{\un c}F^{\un d\ov b\ov c}-\tfrac{1}{4}D^{\un d}F_{\un c}{}^{\ov b\ov c}\big)+G^{\ov a}{}_{\un c\un d}\big(-\tfrac{1}{8}D_{\un b}F^{\un d\ov b\ov c}+\tfrac{1}{4}D^{\un d}F_{\un b}{}^{\ov b\ov c}\big)+\tfrac{1}{2}D^{\ov a}F^{\ov c}{}_{\un b\un d}G^{\ov b}{}_{\un c}{}^{\un d}-\tfrac{1}{2}D^{\ov a}F^{\ov c}{}_{\un c\un d}G^{\ov b}{}_{\un b}{}^{\un d}+\tfrac{1}{2}D^{\ov a}D^{\ov c}F_{\un b\ov d\ov e}G^{\ov d\ov e\ov b}{}_{\un c}-\tfrac{1}{2}D^{\ov a}D^{\ov c}F_{\un c\ov d\ov e}G^{\ov d\ov e\ov b}{}_{\un b}-\tfrac{1}{2}D_{\ov d}D_{\ov e}F_{\un b}{}^{\ov b\ov c}G^{\ov a\ov e\ov d}{}_{\un c}+\tfrac{1}{2}D_{\ov d}D_{\ov e}F_{\un c}{}^{\ov b\ov c}G^{\ov a\ov e\ov d}{}_{\un b}\big]$\allowbreak\ 
$+F_{\un b\ov a\ov b}\big[G_{\ov c}{}^{\ov b}{}_{\un a\ov d\un d}\big(-\tfrac{1}{2}D^{\ov c}D_{\un c}F^{\un d\ov a\ov d}+D^{\ov c}D^{\un d}F_{\un c}{}^{\ov a\ov d}-\tfrac{1}{2}D_{\un c}D^{\ov c}F^{\un d\ov a\ov d}+D^{\un d}D^{\ov c}F_{\un c}{}^{\ov a\ov d}\big)+D_{\ov c}D_{\ov d}F_{\un a}{}^{\ov a}{}_{\ov e}\big(G^{\ov c\ov b\ov e\ov d}{}_{\un c}+G^{\ov d\ov b\ov e\ov c}{}_{\un c}\big)+D_{\ov c}D_{\ov d}F_{\un c}{}^{\ov b}{}_{\ov e}\big(G^{\ov c\ov a\ov e\ov d}{}_{\un a}+G^{\ov d\ov a\ov e\ov c}{}_{\un a}\big)+\tilde G^{\ov a}{}_{\ov c\un a\ov d\un d}\big(\tfrac{1}{2}D_{\un c}D^{\ov d}F^{\un d\ov b\ov c}-D^{\un d}D^{\ov d}F_{\un c}{}^{\ov b\ov c}\big)+\tilde G^{\ov b}{}_{\ov c\un c\ov d\un d}\big(\tfrac{1}{2}D_{\un a}D^{\ov d}F^{\un d\ov a\ov c}-D^{\un d}D^{\ov d}F_{\un a}{}^{\ov a\ov c}\big)+\tfrac{1}{2}D_{\ov c}D^{\ov a}F_{\un a\ov d\ov e}G^{\ov b\ov d\ov e\ov c}{}_{\un c}+\tfrac{1}{2}D_{\ov c}D^{\ov b}F_{\un c\ov d\ov e}G^{\ov a\ov d\ov e\ov c}{}_{\un a}\big]$\allowbreak\ 
$+F_{\un c\ov a\ov b}\big[G_{\ov c}{}^{\ov b}{}_{\un a\ov d\un d}\big(\tfrac{1}{2}D^{\ov c}D_{\un b}F^{\un d\ov a\ov d}-D^{\ov c}D^{\un d}F_{\un b}{}^{\ov a\ov d}+\tfrac{1}{2}D_{\un b}D^{\ov c}F^{\un d\ov a\ov d}-D^{\un d}D^{\ov c}F_{\un b}{}^{\ov a\ov d}\big)+D_{\ov c}D_{\ov d}F_{\un a}{}^{\ov a}{}_{\ov e}\big(-G^{\ov c\ov b\ov e\ov d}{}_{\un b}-G^{\ov d\ov b\ov e\ov c}{}_{\un b}\big)+D_{\ov c}D_{\ov d}F_{\un b}{}^{\ov b}{}_{\ov e}\big(-G^{\ov c\ov a\ov e\ov d}{}_{\un a}-G^{\ov d\ov a\ov e\ov c}{}_{\un a}\big)+\tilde G^{\ov a}{}_{\ov c\un a\ov d\un d}\big(-\tfrac{1}{2}D_{\un b}D^{\ov d}F^{\un d\ov b\ov c}+D^{\un d}D^{\ov d}F_{\un b}{}^{\ov b\ov c}\big)+\tilde G^{\ov b}{}_{\ov c\un b\ov d\un d}\big(-\tfrac{1}{2}D_{\un a}D^{\ov d}F^{\un d\ov a\ov c}+D^{\un d}D^{\ov d}F_{\un a}{}^{\ov a\ov c}\big)-\tfrac{1}{2}D_{\ov c}D^{\ov a}F_{\un a\ov d\ov e}G^{\ov b\ov d\ov e\ov c}{}_{\un b}-\tfrac{1}{2}D_{\ov c}D^{\ov b}F_{\un b\ov d\ov e}G^{\ov a\ov d\ov e\ov c}{}_{\un a}\big]$\allowbreak\ 
$+F_{\un a\ov a\ov b}\big[D_{\ov c}D_{\ov d}F_{\un b}{}^{\ov a}{}_{\ov e}\big(G^{\ov c\ov e\ov b\ov d}{}_{\un c}+G^{\ov d\ov e\ov b\ov c}{}_{\un c}\big)+D_{\ov c}D_{\ov d}F_{\un c}{}^{\ov b}{}_{\ov e}\big(-G^{\ov c\ov a\ov e\ov d}{}_{\un b}-G^{\ov d\ov a\ov e\ov c}{}_{\un b}\big)+\tilde G^{\ov a}{}_{\ov c\un b\ov d\un d}\big(-\tfrac{1}{2}D_{\un c}D^{\ov d}F^{\un d\ov b\ov c}+D^{\un d}D^{\ov d}F_{\un c}{}^{\ov b\ov c}\big)+\tilde G^{\ov a}{}_{\ov c\un c\ov d\un d}\big(\tfrac{1}{2}D_{\un b}D^{\ov d}F^{\un d\ov b\ov c}-D^{\un d}D^{\ov d}F_{\un b}{}^{\ov b\ov c}\big)-\tfrac{1}{2}D_{\ov c}D^{\ov a}F_{\un b\ov d\ov e}G^{\ov b\ov d\ov e\ov c}{}_{\un c}-\tfrac{1}{2}D_{\ov c}D^{\ov b}F_{\un c\ov d\ov e}G^{\ov a\ov d\ov e\ov c}{}_{\un b}\big]$\allowbreak\ 
$+D_{\ov a}D_{\ov b}F_{\un a\ov c\ov d}\big[F^{\ov b}{}_{\un b\un d}\big(G^{\ov a\ov c}{}_{\un c}{}^{\ov d\un d}-\tfrac{1}{2}\tilde G^{\ov c\ov d\un d\ov a}{}_{\un c}\big)+F^{\ov b}{}_{\un c\un d}\big(-G^{\ov a\ov c}{}_{\un b}{}^{\ov d\un d}+\tfrac{1}{2}\tilde G^{\ov c\ov d\un d\ov a}{}_{\un b}\big)+D^{\ov a}F^{\ov b}{}_{\un b\un d}G^{\ov c}{}_{\un c}{}^{\ov d\un d}-D^{\ov a}F^{\ov b}{}_{\un c\un d}G^{\ov c}{}_{\un b}{}^{\ov d\un d}\big]$\allowbreak\ 
$+D_{\ov a}D_{\ov b}F_{\un b\ov c\ov d}\big[F^{\ov b}{}_{\un c\un d}\big(-G^{\ov a\ov d}{}_{\un a}{}^{\ov c\un d}-\tfrac{1}{2}\tilde G^{\ov c\ov d\un d\ov a}{}_{\un a}\big)-F^{\ov a}{}_{\un c\un d}G^{\ov b\ov d}{}_{\un a}{}^{\ov c\un d}+\tfrac{1}{2}F^{\ov b}{}_{\un a\un d}\tilde G^{\ov c\ov d\un d\ov a}{}_{\un c}-D^{\ov a}F^{\ov b}{}_{\un a\un d}G^{\ov c}{}_{\un c}{}^{\ov d\un d}+D^{\ov a}F^{\ov b}{}_{\un c\un d}G^{\ov c}{}_{\un a}{}^{\ov d\un d}\big]$\allowbreak\ 
$+D_{\ov a}D_{\ov b}F_{\un c\ov c\ov d}\big[F^{\ov b}{}_{\un b\un d}\big(G^{\ov a\ov d}{}_{\un a}{}^{\ov c\un d}+\tfrac{1}{2}\tilde G^{\ov c\ov d\un d\ov a}{}_{\un a}\big)+F^{\ov a}{}_{\un b\un d}G^{\ov b\ov d}{}_{\un a}{}^{\ov c\un d}-\tfrac{1}{2}F^{\ov b}{}_{\un a\un d}\tilde G^{\ov c\ov d\un d\ov a}{}_{\un b}+D^{\ov a}F^{\ov b}{}_{\un a\un d}G^{\ov c}{}_{\un b}{}^{\ov d\un d}+D^{\ov a}F^{\ov b}{}_{\un b\un d}G^{\ov c\un d\ov d}{}_{\un a}\big]$
\end{flushleft}

\medskip\noindent\textit{Terms with 5 fluxes and 2 derivatives (1074 terms).}\nopagebreak
\begin{flushleft}\scriptsize
$F_{\un d\ov a\ov b}\big[F_{\ov c\un c\un e}\big(G^{\ov a}{}_{\un b\ov d}{}^{\un e}\{-\tfrac{1}{2}D^{\ov c}D_{\un a}F^{\un d\ov b\ov d}+D^{\ov c}D^{\un d}F_{\un a}{}^{\ov b\ov d}-\tfrac{1}{2}D_{\un a}D^{\ov c}F^{\un d\ov b\ov d}+D^{\un d}D^{\ov c}F_{\un a}{}^{\ov b\ov d}\}+G^{\ov a\un e}{}_{\ov d\un a}\{-\tfrac{1}{2}D^{\ov c}D_{\un b}F^{\un d\ov b\ov d}+D^{\ov c}D^{\un d}F_{\un b}{}^{\ov b\ov d}-\tfrac{1}{2}D_{\un b}D^{\ov c}F^{\un d\ov b\ov d}+D^{\un d}D^{\ov c}F_{\un b}{}^{\ov b\ov d}\}+G^{\ov b\un e}{}_{\ov d\un b}\{-\tfrac{1}{2}D^{\ov c}D_{\un a}F^{\un d\ov a\ov d}+D^{\ov c}D^{\un d}F_{\un a}{}^{\ov a\ov d}-\tfrac{1}{2}D_{\un a}D^{\ov c}F^{\un d\ov a\ov d}+D^{\un d}D^{\ov c}F_{\un a}{}^{\ov a\ov d}\}+D^{\un e}F^{\un d\ov b}{}_{\ov d}\{\tfrac{1}{2}G^{\ov c\ov a}{}_{\un b}{}^{\ov d}{}_{\un a}+\tfrac{1}{2}G^{\ov c\ov d}{}_{\un a}{}^{\ov a}{}_{\un b}\}+D_{\ov d}F^{\ov c}{}_{\un b}{}^{\un d}\{G^{\ov d\ov b}{}_{\un a}{}^{\ov a\un e}+\tfrac{1}{2}\tilde G^{\ov a\ov b\un e\ov d}{}_{\un a}\}+G^{\ov c\ov a}{}_{\un b\ov d}{}^{\un e}\{-D_{\un a}F^{\un d\ov b\ov d}+2D^{\un d}F_{\un a}{}^{\ov b\ov d}\}+G^{\ov c}{}_{\ov d\un a}{}^{\ov a\un e}\{-D_{\un b}F^{\un d\ov b\ov d}+2D^{\un d}F_{\un b}{}^{\ov b\ov d}\}+G^{\ov c}{}_{\ov d\un b}{}^{\ov b\un e}\{-D_{\un a}F^{\un d\ov a\ov d}+2D^{\un d}F_{\un a}{}^{\ov a\ov d}\}+G^{\ov b}{}_{\un a\ov d}{}^{\un e}\{-\tfrac{1}{2}D_{\un b}D^{\ov c}F^{\un d\ov a\ov d}+D^{\un d}D^{\ov c}F_{\un b}{}^{\ov a\ov d}\}+G^{\ov a}{}_{\un b}{}^{\un e}\{-\tfrac{1}{4}D_{\un a}F^{\un d\ov b\ov c}+\tfrac{1}{2}D^{\un d}F_{\un a}{}^{\ov b\ov c}\}+D^{\ov c}F_{\ov d\un b}{}^{\un d}G^{\ov d\ov b}{}_{\un a}{}^{\ov a\un e}-\tfrac{1}{2}D_{\ov d}F^{\ov c}{}_{\un a}{}^{\un d}\tilde G^{\ov a\ov b\un e\ov d}{}_{\un b}+\tfrac{1}{2}D^{\ov c}D_{\ov d}F_{\un a}{}^{\ov a\ov b}G^{\ov d}{}_{\un b}{}^{\un d\un e}%
-\tfrac{1}{2}D^{\ov c}D_{\ov d}F_{\un b}{}^{\ov a\ov b}G^{\ov d}{}_{\un a}{}^{\un d\un e}\big)+F_{\ov c\un b\un e}\big(G^{\ov a}{}_{\un c\ov d}{}^{\un e}\{\tfrac{1}{2}D^{\ov c}D_{\un a}F^{\un d\ov b\ov d}-D^{\ov c}D^{\un d}F_{\un a}{}^{\ov b\ov d}+\tfrac{1}{2}D_{\un a}D^{\ov c}F^{\un d\ov b\ov d}-D^{\un d}D^{\ov c}F_{\un a}{}^{\ov b\ov d}\}+G^{\ov a\un e}{}_{\ov d\un a}\{\tfrac{1}{2}D^{\ov c}D_{\un c}F^{\un d\ov b\ov d}-D^{\ov c}D^{\un d}F_{\un c}{}^{\ov b\ov d}+\tfrac{1}{2}D_{\un c}D^{\ov c}F^{\un d\ov b\ov d}-D^{\un d}D^{\ov c}F_{\un c}{}^{\ov b\ov d}\}+G^{\ov b\un e}{}_{\ov d\un c}\{\tfrac{1}{2}D^{\ov c}D_{\un a}F^{\un d\ov a\ov d}-D^{\ov c}D^{\un d}F_{\un a}{}^{\ov a\ov d}+\tfrac{1}{2}D_{\un a}D^{\ov c}F^{\un d\ov a\ov d}-D^{\un d}D^{\ov c}F_{\un a}{}^{\ov a\ov d}\}+D^{\un e}F^{\un d\ov b}{}_{\ov d}\{-\tfrac{1}{2}G^{\ov c\ov a}{}_{\un c}{}^{\ov d}{}_{\un a}-\tfrac{1}{2}G^{\ov c\ov d}{}_{\un a}{}^{\ov a}{}_{\un c}\}+D_{\ov d}F^{\ov c}{}_{\un c}{}^{\un d}\{-G^{\ov d\ov b}{}_{\un a}{}^{\ov a\un e}-\tfrac{1}{2}\tilde G^{\ov a\ov b\un e\ov d}{}_{\un a}\}+G^{\ov c}{}_{\ov d\un a}{}^{\ov a\un e}\{D_{\un c}F^{\un d\ov b\ov d}-2D^{\un d}F_{\un c}{}^{\ov b\ov d}\}+G^{\ov b}{}_{\un a\ov d}{}^{\un e}\{\tfrac{1}{2}D_{\un c}D^{\ov c}F^{\un d\ov a\ov d}-D^{\un d}D^{\ov c}F_{\un c}{}^{\ov a\ov d}\}-D^{\ov c}F_{\ov d\un c}{}^{\un d}G^{\ov d\ov b}{}_{\un a}{}^{\ov a\un e}+\tfrac{1}{2}D_{\ov d}F^{\ov c}{}_{\un a}{}^{\un d}\tilde G^{\ov a\ov b\un e\ov d}{}_{\un c}-\tfrac{1}{2}D^{\ov c}D_{\ov d}F_{\un a}{}^{\ov a\ov b}G^{\ov d}{}_{\un c}{}^{\un d\un e}+\tfrac{1}{2}D^{\ov c}D_{\ov d}F_{\un c}{}^{\ov a\ov b}G^{\ov d}{}_{\un a}{}^{\un d\un e}\big)+F_{\un e\ov c\ov d}\big(G^{\ov a}{}_{\un b}{}^{\ov d}{}_{\un c}\{\tfrac{1}{4}D_{\un a}D^{\un d}F^{\un e\ov b\ov c}+\tfrac{1}{4}D_{\un a}D^{\un e}F^{\un d\ov b\ov c}%
+\tfrac{1}{2}D^{\un d}D_{\un a}F^{\un e\ov b\ov c}-D^{\un d}D^{\un e}F_{\un a}{}^{\ov b\ov c}+\tfrac{1}{2}D^{\un e}D_{\un a}F^{\un d\ov b\ov c}-D^{\un e}D^{\un d}F_{\un a}{}^{\ov b\ov c}\}+D_{\un a}D^{\ov b}F^{\un d\ov c\ov d}\{\tfrac{1}{4}G^{\ov a}{}_{\un b\un c}{}^{\un e}-\tfrac{1}{4}G^{\ov a}{}_{\un c\un b}{}^{\un e}\}+D^{\un d}D^{\ov b}F_{\un a}{}^{\ov c\ov d}\{-\tfrac{1}{2}G^{\ov a}{}_{\un b\un c}{}^{\un e}+\tfrac{1}{2}G^{\ov a}{}_{\un c\un b}{}^{\un e}\}+G^{\ov a}{}_{\un b}{}^{\ov d}{}_{\un a}\{-\tfrac{1}{2}D^{\un e}D_{\un c}F^{\un d\ov b\ov c}+D^{\un e}D^{\un d}F_{\un c}{}^{\ov b\ov c}\}+G^{\ov a}{}_{\un c}{}^{\ov d}{}_{\un a}\{\tfrac{1}{2}D^{\un e}D_{\un b}F^{\un d\ov b\ov c}-D^{\un e}D^{\un d}F_{\un b}{}^{\ov b\ov c}\}+G^{\ov a}{}_{\un b\un a}{}^{\un e}\{-\tfrac{1}{4}D_{\un c}D^{\ov b}F^{\un d\ov c\ov d}+\tfrac{1}{2}D^{\un d}D^{\ov b}F_{\un c}{}^{\ov c\ov d}\}+G^{\ov a}{}_{\un c\un a}{}^{\un e}\{\tfrac{1}{4}D_{\un b}D^{\ov b}F^{\un d\ov c\ov d}-\tfrac{1}{2}D^{\un d}D^{\ov b}F_{\un b}{}^{\ov c\ov d}\}\big)+D_{\ov c}F_{\un c\ov d\ov e}\big(G^{\ov a\ov b\ov c}{}_{\un a}\{-\tfrac{1}{8}D_{\un b}F^{\un d\ov d\ov e}+\tfrac{1}{4}D^{\un d}F_{\un b}{}^{\ov d\ov e}\}+G^{\ov a\ov d\ov c}{}_{\un b}\{D_{\un a}F^{\un d\ov b\ov e}-2D^{\un d}F_{\un a}{}^{\ov b\ov e}\}+G^{\ov a\ov e\ov c}{}_{\un a}\{D_{\un b}F^{\un d\ov b\ov d}-2D^{\un d}F_{\un b}{}^{\ov b\ov d}\}+G^{\ov d\ov e\ov a}{}_{\un b}\{-\tfrac{1}{4}D_{\un a}F^{\un d\ov b\ov c}+\tfrac{1}{2}D^{\un d}F_{\un a}{}^{\ov b\ov c}\}+\tfrac{1}{2}D^{\ov b}F^{\un d\ov d\ov e}G^{\ov a}{}_{\un b}{}^{\ov c}{}_{\un a}+\tfrac{1}{2}D^{\ov c}F^{\ov e}{}_{\un b}{}^{\un d}G^{\ov a\ov b\ov d}{}_{\un a}-\tfrac{3}{2}D^{\ov c}F^{\un d\ov a\ov e}G^{\ov b}{}_{\un b}{}^{\ov d}{}_{\un a}-\tfrac{3}{2}D^{\ov c}F^{\un d\ov b\ov e}G^{\ov a}{}_{\un a}{}^{\ov d}{}_{\un b}%
+\tfrac{1}{4}D^{\ov c}F^{\un d\ov d\ov e}G^{\ov a}{}_{\un b}{}^{\ov b}{}_{\un a}\big)+F_{\un b\ov c\ov d}\big(G^{\ov a\ov d}{}_{\ov e\un a}\{-\tfrac{1}{2}D^{\ov e}D_{\un c}F^{\un d\ov b\ov c}+D^{\ov e}D^{\un d}F_{\un c}{}^{\ov b\ov c}-\tfrac{1}{2}D_{\un c}D^{\ov e}F^{\un d\ov b\ov c}+D^{\un d}D^{\ov e}F_{\un c}{}^{\ov b\ov c}\}+G^{\ov a}{}_{\un e}{}^{\ov d}{}_{\un a}\{-\tfrac{1}{2}D_{\un c}D^{\un d}F^{\un e\ov b\ov c}+\tfrac{1}{4}D_{\un c}D^{\un e}F^{\un d\ov b\ov c}-\tfrac{1}{2}D^{\un e}D_{\un c}F^{\un d\ov b\ov c}+D^{\un e}D^{\un d}F_{\un c}{}^{\ov b\ov c}\}+G^{\ov c}{}_{\un a}{}^{\un d}{}_{\un e}\{-\tfrac{1}{4}D_{\un c}D^{\ov d}F^{\un e\ov a\ov b}+\tfrac{1}{2}D^{\un e}D^{\ov d}F_{\un c}{}^{\ov a\ov b}\}-\tfrac{1}{2}D_{\ov e}F^{\ov c}{}_{\un a}{}^{\un d}G^{\ov d\ov a\ov b\ov e}{}_{\un c}-\tfrac{1}{2}D_{\ov e}F^{\ov d}{}_{\un c}{}^{\un d}G^{\ov c\ov a\ov b\ov e}{}_{\un a}\big)+F_{\un c\ov c\ov d}\big(G^{\ov a\ov d}{}_{\ov e\un a}\{\tfrac{1}{2}D^{\ov e}D_{\un b}F^{\un d\ov b\ov c}-D^{\ov e}D^{\un d}F_{\un b}{}^{\ov b\ov c}+\tfrac{1}{2}D_{\un b}D^{\ov e}F^{\un d\ov b\ov c}-D^{\un d}D^{\ov e}F_{\un b}{}^{\ov b\ov c}\}+G^{\ov a}{}_{\un e}{}^{\ov d}{}_{\un a}\{\tfrac{1}{2}D_{\un b}D^{\un d}F^{\un e\ov b\ov c}-\tfrac{1}{4}D_{\un b}D^{\un e}F^{\un d\ov b\ov c}+\tfrac{1}{2}D^{\un e}D_{\un b}F^{\un d\ov b\ov c}-D^{\un e}D^{\un d}F_{\un b}{}^{\ov b\ov c}\}+G^{\ov c}{}_{\un a}{}^{\un d}{}_{\un e}\{\tfrac{1}{4}D_{\un b}D^{\ov d}F^{\un e\ov a\ov b}-\tfrac{1}{2}D^{\un e}D^{\ov d}F_{\un b}{}^{\ov a\ov b}\}+\tfrac{1}{2}D_{\ov e}F^{\ov c}{}_{\un a}{}^{\un d}G^{\ov d\ov a\ov b\ov e}{}_{\un b}+\tfrac{1}{2}D_{\ov e}F^{\ov d}{}_{\un b}{}^{\un d}G^{\ov c\ov a\ov b\ov e}{}_{\un a}\big)+D_{\un b}F_{\un e\ov c\ov d}\big(D^{\un e}F^{\un d\ov a\ov d}\{-\tfrac{3}{4}G^{\ov b}{}_{\un a}{}^{\ov c}{}_{\un c}%
+\tfrac{3}{4}G^{\ov b}{}_{\un c}{}^{\ov c}{}_{\un a}\}+G^{\ov a}{}_{\un c}{}^{\ov c\un e}\{-\tfrac{1}{2}D_{\un a}F^{\un d\ov b\ov d}+D^{\un d}F_{\un a}{}^{\ov b\ov d}\}+G^{\ov a\un e\ov b}{}_{\un a}\{-\tfrac{1}{8}D_{\un c}F^{\un d\ov c\ov d}+\tfrac{1}{4}D^{\un d}F_{\un c}{}^{\ov c\ov d}\}+G^{\ov b}{}_{\un a}{}^{\ov c\un e}\{-\tfrac{1}{2}D_{\un c}F^{\un d\ov a\ov d}+D^{\un d}F_{\un c}{}^{\ov a\ov d}\}-\tfrac{5}{4}D^{\un d}F^{\un e\ov b\ov c}G^{\ov a}{}_{\un c}{}^{\ov d}{}_{\un a}\big)+D_{\un a}F_{\un e\ov c\ov d}\big(G^{\ov a}{}_{\un b}{}^{\ov b\un e}\{-\tfrac{1}{8}D_{\un c}F^{\un d\ov c\ov d}+\tfrac{1}{4}D^{\un d}F_{\un c}{}^{\ov c\ov d}\}+G^{\ov a}{}_{\un b}{}^{\ov d}{}_{\un c}\{-\tfrac{5}{4}D^{\un d}F^{\un e\ov b\ov c}+\tfrac{3}{4}D^{\un e}F^{\un d\ov b\ov c}\}+G^{\ov a}{}_{\un c}{}^{\ov b\un e}\{\tfrac{1}{8}D_{\un b}F^{\un d\ov c\ov d}-\tfrac{1}{4}D^{\un d}F_{\un b}{}^{\ov c\ov d}\}+G^{\ov b}{}_{\un c}{}^{\ov c}{}_{\un b}\{\tfrac{5}{4}D^{\un d}F^{\un e\ov a\ov d}-\tfrac{3}{4}D^{\un e}F^{\un d\ov a\ov d}\}\big)+D_{\un e}F_{\un a\ov c\ov d}\big(G^{\ov a}{}_{\un b}{}^{\ov b\un e}\{\tfrac{1}{4}D_{\un c}F^{\un d\ov c\ov d}-\tfrac{1}{2}D^{\un d}F_{\un c}{}^{\ov c\ov d}\}+G^{\ov a}{}_{\un b}{}^{\ov d}{}_{\un c}\{2D^{\un d}F^{\un e\ov b\ov c}-\tfrac{1}{2}D^{\un e}F^{\un d\ov b\ov c}\}+G^{\ov a}{}_{\un c}{}^{\ov b\un e}\{-\tfrac{1}{4}D_{\un b}F^{\un d\ov c\ov d}+\tfrac{1}{2}D^{\un d}F_{\un b}{}^{\ov c\ov d}\}+G^{\ov b}{}_{\un c}{}^{\ov c}{}_{\un b}\{-2D^{\un d}F^{\un e\ov a\ov d}+\tfrac{1}{2}D^{\un e}F^{\un d\ov a\ov d}\}\big)+D_{\un e}F_{\un b\ov c\ov d}\big(G^{\ov a}{}_{\un c}{}^{\ov c\un e}\{D_{\un a}F^{\un d\ov b\ov d}-2D^{\un d}F_{\un a}{}^{\ov b\ov d}\}+G^{\ov a}{}_{\un c}{}^{\ov d}{}_{\un a}\{2D^{\un d}F^{\un e\ov b\ov c}-\tfrac{1}{2}D^{\un e}F^{\un d\ov b\ov c}\}+G^{\ov a\un e\ov b}{}_{\un a}\{\tfrac{1}{4}D_{\un c}F^{\un d\ov c\ov d}%
-\tfrac{1}{2}D^{\un d}F_{\un c}{}^{\ov c\ov d}\}+G^{\ov b}{}_{\un a}{}^{\ov c\un e}\{D_{\un c}F^{\un d\ov a\ov d}-2D^{\un d}F_{\un c}{}^{\ov a\ov d}\}\big)+D_{\ov c}F_{\un b\ov d\ov e}\big(G^{\ov a\ov b\ov c}{}_{\un a}\{\tfrac{1}{8}D_{\un c}F^{\un d\ov d\ov e}-\tfrac{1}{4}D^{\un d}F_{\un c}{}^{\ov d\ov e}\}+G^{\ov a\ov e\ov c}{}_{\un a}\{-D_{\un c}F^{\un d\ov b\ov d}+2D^{\un d}F_{\un c}{}^{\ov b\ov d}\}+\tfrac{1}{2}D^{\ov a}F^{\un d\ov d\ov e}G^{\ov b}{}_{\un c}{}^{\ov c}{}_{\un a}-\tfrac{1}{2}D^{\ov c}F^{\ov e}{}_{\un c}{}^{\un d}G^{\ov a\ov b\ov d}{}_{\un a}+\tfrac{3}{2}D^{\ov c}F^{\un d\ov a\ov e}G^{\ov b}{}_{\un c}{}^{\ov d}{}_{\un a}+\tfrac{3}{2}D^{\ov c}F^{\un d\ov b\ov e}G^{\ov a}{}_{\un a}{}^{\ov d}{}_{\un c}\big)+F_{\ov c\un a\un e}\big(D^{\un e}F^{\un d\ov a}{}_{\ov d}\{\tfrac{1}{2}G^{\ov c\ov b}{}_{\un b}{}^{\ov d}{}_{\un c}-\tfrac{1}{2}G^{\ov c\ov b}{}_{\un c}{}^{\ov d}{}_{\un b}\}-\tfrac{1}{2}D_{\ov d}F^{\ov c}{}_{\un b}{}^{\un d}\tilde G^{\ov a\ov b\un e\ov d}{}_{\un c}+\tfrac{1}{2}D_{\ov d}F^{\ov c}{}_{\un c}{}^{\un d}\tilde G^{\ov a\ov b\un e\ov d}{}_{\un b}+\tfrac{1}{2}D^{\ov c}D_{\ov d}F_{\un b}{}^{\ov a\ov b}G^{\ov d}{}_{\un c}{}^{\un d\un e}-\tfrac{1}{2}D^{\ov c}D_{\ov d}F_{\un c}{}^{\ov a\ov b}G^{\ov d}{}_{\un b}{}^{\un d\un e}\big)+D_{\un c}F_{\un e\ov c\ov d}\big(D^{\un e}F^{\un d\ov a\ov d}\{\tfrac{3}{4}G^{\ov b}{}_{\un a}{}^{\ov c}{}_{\un b}-\tfrac{3}{4}G^{\ov b}{}_{\un b}{}^{\ov c}{}_{\un a}\}+G^{\ov a}{}_{\un b}{}^{\ov c\un e}\{\tfrac{1}{2}D_{\un a}F^{\un d\ov b\ov d}-D^{\un d}F_{\un a}{}^{\ov b\ov d}\}+\tfrac{5}{4}D^{\un d}F^{\un e\ov b\ov c}G^{\ov a}{}_{\un b}{}^{\ov d}{}_{\un a}\big)+D_{\un e}F_{\un c\ov c\ov d}\big(G^{\ov a}{}_{\un b}{}^{\ov c\un e}\{-D_{\un a}F^{\un d\ov b\ov d}+2D^{\un d}F_{\un a}{}^{\ov b\ov d}\}+G^{\ov a}{}_{\un b}{}^{\ov d}{}_{\un a}\{-2D^{\un d}F^{\un e\ov b\ov c}%
+\tfrac{1}{2}D^{\un e}F^{\un d\ov b\ov c}\}\big)+D_{\ov c}F_{\un a\ov d\ov e}\big(D^{\ov b}F^{\un d\ov d\ov e}\{-\tfrac{1}{2}G^{\ov a}{}_{\un b}{}^{\ov c}{}_{\un c}+\tfrac{1}{2}G^{\ov a}{}_{\un c}{}^{\ov c}{}_{\un b}\}-\tfrac{1}{2}D^{\ov c}F^{\ov e}{}_{\un b}{}^{\un d}G^{\ov a\ov b\ov d}{}_{\un c}+\tfrac{1}{2}D^{\ov c}F^{\ov e}{}_{\un c}{}^{\un d}G^{\ov a\ov b\ov d}{}_{\un b}\big)+G_{\ov c}{}^{\ov b}{}_{\un b\ov d\un c}\big(-2G^{\ov c\ov d\un d\ov a}{}_{\un a}+2G^{\un d\ov d\ov a\ov c}{}_{\un a}-G_{\un a}{}^{\ov c\un d\ov d\ov a}+G^{\un d\ov c}{}_{\un a}{}^{\ov d\ov a}\big)+G_{\ov c}{}^{\ov b}{}_{\un c\ov d\un b}\big(2G^{\ov c\ov d\un d\ov a}{}_{\un a}-2G^{\un d\ov d\ov a\ov c}{}_{\un a}+G_{\un a}{}^{\ov c\un d\ov d\ov a}-G^{\un d\ov c}{}_{\un a}{}^{\ov d\ov a}\big)+G_{\ov c\ov d\un a}{}^{\ov a}{}_{\un c}\big(-2G^{\ov c\ov b\un d\ov d}{}_{\un b}-2G^{\ov c\ov d}{}_{\un b}{}^{\ov b\un d}+2G^{\un d\ov b\ov d\ov c}{}_{\un b}+G^{\un d\ov c}{}_{\un b}{}^{\ov b\ov d}\big)+G_{\ov c\ov d\un c}{}^{\ov b\un d}\big(2G^{\ov c\ov a}{}_{\un b}{}^{\ov d}{}_{\un a}+2G^{\ov c\ov d}{}_{\un a}{}^{\ov a}{}_{\un b}-2\tilde G^{\ov a\ov d}{}_{\un a}{}^{\ov c}{}_{\un b}+2\tilde G^{\ov a\ov d}{}_{\un b}{}^{\ov c}{}_{\un a}\big)+G_{\ov c\ov d}{}^{\un d\ov a}{}_{\un b}\big(2G^{\ov c\ov b}{}_{\un a}{}^{\ov d}{}_{\un c}-2G^{\ov c\ov d}{}_{\un a}{}^{\ov b}{}_{\un c}-2\tilde G^{\ov d\ov b}{}_{\un a}{}^{\ov c}{}_{\un c}+2\tilde G^{\ov d\ov b}{}_{\un c}{}^{\ov c}{}_{\un a}\big)+G_{\ov c\ov d}{}^{\un d\ov a}{}_{\un c}\big(-2G^{\ov c\ov b}{}_{\un a}{}^{\ov d}{}_{\un b}+2G^{\ov c\ov d}{}_{\un a}{}^{\ov b}{}_{\un b}+2\tilde G^{\ov d\ov b}{}_{\un a}{}^{\ov c}{}_{\un b}-2\tilde G^{\ov d\ov b}{}_{\un b}{}^{\ov c}{}_{\un a}\big)+G_{\un a}{}^{\ov a\un d}{}_{\ov c\un e}\big(-\tfrac{1}{2}G_{\un b}{}^{\ov c\un e\ov b}{}_{\un c}%
+\tfrac{1}{2}G_{\un c}{}^{\ov c\un e\ov b}{}_{\un b}+G^{\un e\ov c}{}_{\un b}{}^{\ov b}{}_{\un c}-G^{\un e\ov c}{}_{\un c}{}^{\ov b}{}_{\un b}\big)+G^{\un d\ov a}{}_{\un a\ov c\un e}\big(G_{\un b}{}^{\ov c\un e\ov b}{}_{\un c}-G_{\un c}{}^{\ov c\un e\ov b}{}_{\un b}-2G^{\un e\ov c}{}_{\un b}{}^{\ov b}{}_{\un c}+2G^{\un e\ov c}{}_{\un c}{}^{\ov b}{}_{\un b}\big)+D_{\ov c}F_{\ov d\un c}{}^{\un d}\big(-\tfrac{1}{2}F_{\un a}{}^{\ov d}{}_{\ov e}G^{\ov e\ov a\ov b\ov c}{}_{\un b}-D^{\ov c}F^{\ov d}{}_{\un a\un e}G^{\ov a}{}_{\un b}{}^{\ov b\un e}-D^{\ov c}F^{\ov d}{}_{\un b\un e}G^{\ov a\un e\ov b}{}_{\un a}\big)+G_{\ov c}{}^{\ov a}{}_{\un c\ov d}{}^{\un d}\big(-2G^{\ov c\ov b}{}_{\un a}{}^{\ov d}{}_{\un b}+2\tilde G^{\ov d\ov b}{}_{\un a}{}^{\ov c}{}_{\un b}-2\tilde G^{\ov d\ov b}{}_{\un b}{}^{\ov c}{}_{\un a}\big)+\tilde G^{\ov a}{}_{\ov c\un a\ov d\un c}\big(\tfrac{1}{2}G^{\ov d\ov b\un d\ov c}{}_{\un b}+2G^{\ov d\ov c}{}_{\un b}{}^{\ov b\un d}-G^{\un d\ov d}{}_{\un b}{}^{\ov b\ov c}\big)+G_{\ov c\un c}{}^{\un d}\big(\tfrac{1}{2}G^{\ov c\ov b}{}_{\un a}{}^{\ov a}{}_{\un b}-\tfrac{1}{4}\tilde G^{\ov a\ov b}{}_{\un a}{}^{\ov c}{}_{\un b}+\tfrac{1}{4}\tilde G^{\ov a\ov b}{}_{\un b}{}^{\ov c}{}_{\un a}\big)+G^{\un d}{}_{\ov c\un c}{}^{\ov b}{}_{\ov d}\big(-G^{\ov c\ov a}{}_{\un b}{}^{\ov d}{}_{\un a}-G^{\ov c\ov d}{}_{\un a}{}^{\ov a}{}_{\un b}+\tilde G^{\ov a\ov d}{}_{\un a}{}^{\ov c}{}_{\un b}\big)+D_{\ov c}F_{\ov d\un b}{}^{\un d}\big(\tfrac{1}{2}F_{\un a}{}^{\ov d}{}_{\ov e}G^{\ov e\ov a\ov b\ov c}{}_{\un c}+D^{\ov c}F^{\ov d}{}_{\un a\un e}G^{\ov a}{}_{\un c}{}^{\ov b\un e}\big)+G_{\ov c}{}^{\ov a}{}_{\un b\ov d\un c}\big(2G^{\ov c\ov b}{}_{\un a}{}^{\ov d\un d}-2\tilde G^{\ov d\ov b}{}_{\un a}{}^{\ov c\un d}\big)+G_{\ov c}{}^{\ov a}{}_{\un b\ov d}{}^{\un d}\big(2G^{\ov c\ov b}{}_{\un a}{}^{\ov d}{}_{\un c}%
-2\tilde G^{\ov d\ov b}{}_{\un a}{}^{\ov c}{}_{\un c}\big)+G_{\ov c}{}^{\ov a}{}_{\un c\ov d\un a}\big(2G^{\un d\ov b\ov d\ov c}{}_{\un b}+G^{\un d\ov c}{}_{\un b}{}^{\ov b\ov d}\big)+G_{\ov c}{}^{\ov a}{}_{\un c\ov d\un b}\big(-2G^{\ov c\ov b}{}_{\un a}{}^{\ov d\un d}+2\tilde G^{\ov d\ov b}{}_{\un a}{}^{\ov c\un d}\big)+G_{\ov c}{}^{\ov b\un d}{}_{\ov d\un a}\big(-\tfrac{1}{2}\tilde G^{\ov a\ov d}{}_{\un b}{}^{\ov c}{}_{\un c}+\tfrac{1}{2}\tilde G^{\ov a\ov d}{}_{\un c}{}^{\ov c}{}_{\un b}\big)+G_{\ov c}{}^{\ov b\un d}{}_{\ov d\un c}\big(-\tfrac{1}{2}\tilde G^{\ov a\ov d}{}_{\un a}{}^{\ov c}{}_{\un b}+\tfrac{1}{2}\tilde G^{\ov a\ov d}{}_{\un b}{}^{\ov c}{}_{\un a}\big)+G_{\ov c\ov d}{}^{\un d\ov a}{}_{\un a}\big(2\tilde G^{\ov d\ov b}{}_{\un b}{}^{\ov c}{}_{\un c}-2\tilde G^{\ov d\ov b}{}_{\un c}{}^{\ov c}{}_{\un b}\big)+G_{\ov c\un b}{}^{\un d}\big(-\tfrac{1}{2}G^{\ov c\ov b}{}_{\un a}{}^{\ov a}{}_{\un c}+\tfrac{1}{4}\tilde G^{\ov a\ov b}{}_{\un a}{}^{\ov c}{}_{\un c}\big)+G^{\un d\ov b}{}_{\ov c\ov d\un c}\big(-2G^{\ov d\ov a}{}_{\un b}{}^{\ov c}{}_{\un a}-2G^{\ov d\ov c}{}_{\un a}{}^{\ov a}{}_{\un b}\big)+G_{\un a\ov c}{}^{\un d}{}_{\ov d}{}^{\ov a}\big(\tfrac{1}{2}\tilde G^{\ov d\ov b}{}_{\un b}{}^{\ov c}{}_{\un c}-\tfrac{1}{2}\tilde G^{\ov d\ov b}{}_{\un c}{}^{\ov c}{}_{\un b}\big)+G_{\un b\ov c}{}^{\un d}{}_{\ov d}{}^{\ov a}\big(G^{\ov c\ov b}{}_{\un a}{}^{\ov d}{}_{\un c}-\tfrac{1}{2}\tilde G^{\ov d\ov b}{}_{\un a}{}^{\ov c}{}_{\un c}\big)+G_{\un c\ov c}{}^{\un d}{}_{\ov d}{}^{\ov a}\big(-G^{\ov c\ov b}{}_{\un a}{}^{\ov d}{}_{\un b}+\tfrac{1}{2}\tilde G^{\ov d\ov b}{}_{\un a}{}^{\ov c}{}_{\un b}\big)+G^{\un d}{}_{\ov c\un a}{}^{\ov b}{}_{\ov d}\big(\tilde G^{\ov a\ov d}{}_{\un b}{}^{\ov c}{}_{\un c}-\tilde G^{\ov a\ov d}{}_{\un c}{}^{\ov c}{}_{\un b}\big)+G_{\un a}{}^{\ov b}{}_{\un e}{}^{\ov a}{}_{\un b}\big(\tfrac{1}{8}G_{\un c}{}^{\un d\un e}%
-\tfrac{1}{4}G^{\un d}{}_{\un c}{}^{\un e}\big)+G_{\un a}{}^{\ov b}{}_{\un e}{}^{\ov a}{}_{\un c}\big(-\tfrac{1}{8}G_{\un b}{}^{\un d\un e}+\tfrac{1}{4}G^{\un d}{}_{\un b}{}^{\un e}\big)+G_{\un e}{}^{\ov b}{}_{\un a}{}^{\ov a}{}_{\un b}\big(-\tfrac{1}{4}G_{\un c}{}^{\un d\un e}+\tfrac{1}{2}G^{\un d}{}_{\un c}{}^{\un e}\big)+G_{\un e}{}^{\ov b}{}_{\un a}{}^{\ov a}{}_{\un c}\big(\tfrac{1}{4}G_{\un b}{}^{\un d\un e}-\tfrac{1}{2}G^{\un d}{}_{\un b}{}^{\un e}\big)+2G_{\ov c}{}^{\ov b}{}_{\un c\ov d\un a}\tilde G^{\ov d\ov a}{}_{\un b}{}^{\ov c\un d}-\tfrac{1}{2}G_{\ov c}{}^{\ov b\un d}{}_{\ov d\un b}\tilde G^{\ov a\ov d}{}_{\un c}{}^{\ov c}{}_{\un a}+\tilde G^{\ov b}{}_{\ov c\un b\ov d\un a}G^{\un d\ov d}{}_{\un c}{}^{\ov a\ov c}-\tilde G^{\ov b}{}_{\ov c\un c\ov d\un a}G^{\un d\ov d}{}_{\un b}{}^{\ov a\ov c}+\tfrac{1}{2}\tilde G_{\ov c}{}^{\ov b}{}_{\un b\ov d\un a}G_{\un c}{}^{\ov d\un d\ov a\ov c}-\tfrac{1}{2}\tilde G_{\ov c}{}^{\ov b}{}_{\un c\ov d\un a}G_{\un b}{}^{\ov d\un d\ov a\ov c}\big]$\allowbreak\ 
$+D_{\ov a}F_{\un d\ov b\ov c}\big[F^{\ov a}{}_{\un b\un e}\big(D_{\un c}F^{\un d\ov c}{}_{\ov d}\{-G^{\ov b}{}_{\un a}{}^{\ov d\un e}+G^{\ov b\un e\ov d}{}_{\un a}\}+D^{\un d}F_{\un c}{}^{\ov c}{}_{\ov d}\{2G^{\ov b}{}_{\un a}{}^{\ov d\un e}-2G^{\ov b\un e\ov d}{}_{\un a}\}+G^{\ov b}{}_{\un c\ov d}{}^{\un e}\{D_{\un a}F^{\un d\ov c\ov d}-2D^{\un d}F_{\un a}{}^{\ov c\ov d}\}+G^{\ov c\un e}{}_{\ov d\un c}\{D_{\un a}F^{\un d\ov b\ov d}-2D^{\un d}F_{\un a}{}^{\ov b\ov d}\}\big)+F^{\ov a}{}_{\un c\un e}\big(D_{\un b}F^{\un d\ov c}{}_{\ov d}\{G^{\ov b}{}_{\un a}{}^{\ov d\un e}-G^{\ov b\un e\ov d}{}_{\un a}\}+D^{\un d}F_{\un b}{}^{\ov c}{}_{\ov d}\{-2G^{\ov b}{}_{\un a}{}^{\ov d\un e}+2G^{\ov b\un e\ov d}{}_{\un a}\}+G^{\ov b}{}_{\un b\ov d}{}^{\un e}\{-D_{\un a}F^{\un d\ov c\ov d}+2D^{\un d}F_{\un a}{}^{\ov c\ov d}\}+G^{\ov c\un e}{}_{\ov d\un b}\{-D_{\un a}F^{\un d\ov b\ov d}+2D^{\un d}F_{\un a}{}^{\ov b\ov d}\}\big)+G^{\ov b}{}_{\un b\ov d\un a}\big(F_{\un c}{}^{\un d}{}_{\un e}D^{\ov a}F^{\un e\ov c\ov d}-G^{\ov a\ov c}{}_{\un c}{}^{\ov d\un d}+G^{\ov a\ov c\un d\ov d}{}_{\un c}-\tilde G^{\ov c\ov d}{}_{\un c}{}^{\ov a\un d}+\tfrac{1}{2}G_{\un c}{}^{\ov c\ov d\ov a\un d}-G^{\un d\ov c\ov d\ov a}{}_{\un c}+\tfrac{1}{2}G_{\un c}{}^{\ov a\un d\ov c\ov d}-G^{\un d\ov a}{}_{\un c}{}^{\ov c\ov d}\big)+G^{\ov a}{}_{\un a\ov d\un b}\big(G^{\ov d\ov c}{}_{\un c}{}^{\ov b\un d}-G^{\ov d\ov c\un d\ov b}{}_{\un c}-\tfrac{1}{2}\tilde G^{\ov b\ov c}{}_{\un c}{}^{\ov d\un d}+\tfrac{1}{2}\tilde G^{\ov b\ov c\un d\ov d}{}_{\un c}-\tfrac{1}{2}G^{\un d\ov b\ov c\ov d}{}_{\un c}+\tfrac{1}{4}G_{\un c}{}^{\ov d\un d\ov b\ov c}-\tfrac{1}{2}G^{\un d\ov d}{}_{\un c}{}^{\ov b\ov c}\big)+G^{\ov a}{}_{\un b\ov d\un a}\big(-\tfrac{1}{2}F_{\un c}{}^{\un d}{}_{\un e}D^{\ov d}F^{\un e\ov b\ov c}-G^{\ov d\ov c}{}_{\un c}{}^{\ov b\un d}%
+\tfrac{1}{2}\tilde G^{\ov b\ov c}{}_{\un c}{}^{\ov d\un d}-\tfrac{1}{2}\tilde G^{\ov b\ov c\un d\ov d}{}_{\un c}+\tfrac{1}{2}G^{\un d\ov b\ov c\ov d}{}_{\un c}-\tfrac{1}{4}G_{\un c}{}^{\ov d\un d\ov b\ov c}+\tfrac{1}{2}G^{\un d\ov d}{}_{\un c}{}^{\ov b\ov c}\big)+G^{\ov b}{}_{\un a\ov d\un b}\big(-G^{\ov a\ov c\un d\ov d}{}_{\un c}-\tfrac{3}{2}G^{\ov a\ov d}{}_{\un c}{}^{\ov c\un d}+\tilde G^{\ov c\ov d}{}_{\un c}{}^{\ov a\un d}-\tfrac{1}{2}G_{\un c}{}^{\ov c\ov d\ov a\un d}+G^{\un d\ov c\ov d\ov a}{}_{\un c}-\tfrac{1}{2}G_{\un c}{}^{\ov a\un d\ov c\ov d}+G^{\un d\ov a}{}_{\un c}{}^{\ov c\ov d}\big)+G^{\ov b}{}_{\un a\ov d\un c}\big(G^{\ov a\ov c\un d\ov d}{}_{\un b}+\tfrac{3}{2}G^{\ov a\ov d}{}_{\un b}{}^{\ov c\un d}-\tilde G^{\ov c\ov d}{}_{\un b}{}^{\ov a\un d}+\tfrac{1}{2}G_{\un b}{}^{\ov c\ov d\ov a\un d}-G^{\un d\ov c\ov d\ov a}{}_{\un b}+\tfrac{1}{2}G_{\un b}{}^{\ov a\un d\ov c\ov d}-G^{\un d\ov a}{}_{\un b}{}^{\ov c\ov d}\big)+G^{\ov b}{}_{\un b\ov d\un c}\big(-F_{\un a}{}^{\un d}{}_{\un e}D^{\ov a}F^{\un e\ov c\ov d}+G^{\ov a\ov c}{}_{\un a}{}^{\ov d\un d}-\tilde G^{\ov d\ov c}{}_{\un a}{}^{\ov a\un d}-\tfrac{1}{2}G_{\un a}{}^{\ov c\ov d\ov a\un d}+G^{\un d\ov c\ov d\ov a}{}_{\un a}-\tfrac{1}{2}G_{\un a}{}^{\ov a\un d\ov c\ov d}+G^{\un d\ov a}{}_{\un a}{}^{\ov c\ov d}\big)+G^{\ov a}{}_{\un a\ov d\un c}\big(-G^{\ov d\ov c}{}_{\un b}{}^{\ov b\un d}+\tfrac{1}{2}\tilde G^{\ov b\ov c}{}_{\un b}{}^{\ov d\un d}-\tfrac{1}{2}\tilde G^{\ov b\ov c\un d\ov d}{}_{\un b}+\tfrac{1}{2}G^{\un d\ov b\ov c\ov d}{}_{\un b}-\tfrac{1}{4}G_{\un b}{}^{\ov d\un d\ov b\ov c}+\tfrac{1}{2}G^{\un d\ov d}{}_{\un b}{}^{\ov b\ov c}\big)+G^{\ov a}{}_{\un c\ov d\un a}\big(\tfrac{1}{2}F_{\un b}{}^{\un d}{}_{\un e}D^{\ov d}F^{\un e\ov b\ov c}+G^{\ov d\ov c}{}_{\un b}{}^{\ov b\un d}-G^{\ov d\ov c\un d\ov b}{}_{\un b}%
-\tfrac{1}{2}G^{\un d\ov b\ov c\ov d}{}_{\un b}+\tfrac{1}{4}G_{\un b}{}^{\ov d\un d\ov b\ov c}-\tfrac{1}{2}G^{\un d\ov d}{}_{\un b}{}^{\ov b\ov c}\big)+G^{\ov a}{}_{\un c\ov d\un b}\big(-G^{\ov d\ov b\un d\ov c}{}_{\un a}-G^{\ov d\ov c}{}_{\un a}{}^{\ov b\un d}-\tfrac{1}{4}G_{\un a}{}^{\ov b\ov c\ov d\un d}+\tfrac{1}{2}G^{\un d\ov b\ov c\ov d}{}_{\un a}-\tfrac{1}{4}G_{\un a}{}^{\ov d\un d\ov b\ov c}+\tfrac{1}{2}G^{\un d\ov d}{}_{\un a}{}^{\ov b\ov c}\big)+F_{\un a}{}^{\un d}{}_{\un e}\big(-2D^{\ov a}F_{\un b}{}^{\ov c}{}_{\ov d}G^{\ov b\un e\ov d}{}_{\un c}+2D^{\ov a}F_{\un c}{}^{\ov c}{}_{\ov d}G^{\ov b\un e\ov d}{}_{\un b}+\tfrac{1}{2}D_{\ov d}F_{\un b}{}^{\ov b\ov c}G^{\ov a\un e\ov d}{}_{\un c}-\tfrac{1}{2}D_{\ov d}F_{\un c}{}^{\ov b\ov c}G^{\ov a\un e\ov d}{}_{\un b}+\tfrac{1}{2}D_{\ov d}F^{\un e\ov b\ov c}G^{\ov a}{}_{\un b}{}^{\ov d}{}_{\un c}\big)+G^{\ov b}{}_{\un c\ov d\un a}\big(-F_{\un b}{}^{\un d}{}_{\un e}D^{\ov a}F^{\un e\ov c\ov d}-\tfrac{1}{2}G_{\un b}{}^{\ov c\ov d\ov a\un d}+G^{\un d\ov c\ov d\ov a}{}_{\un b}-\tfrac{1}{2}G_{\un b}{}^{\ov a\un d\ov c\ov d}+G^{\un d\ov a}{}_{\un b}{}^{\ov c\ov d}\big)+F_{\ov d\un b\un e}\big(G^{\ov b}{}_{\un a}{}^{\ov c\un e}\{-\tfrac{1}{2}D_{\un c}F^{\un d\ov a\ov d}+D^{\un d}F_{\un c}{}^{\ov a\ov d}\}+G^{\ov b}{}_{\un c}{}^{\ov c\un e}\{\tfrac{1}{2}D_{\un a}F^{\un d\ov a\ov d}-D^{\un d}F_{\un a}{}^{\ov a\ov d}\}\big)+F_{\ov d\un c\un e}\big(G^{\ov b}{}_{\un a}{}^{\ov c\un e}\{\tfrac{1}{2}D_{\un b}F^{\un d\ov a\ov d}-D^{\un d}F_{\un b}{}^{\ov a\ov d}\}+G^{\ov b}{}_{\un b}{}^{\ov c\un e}\{-\tfrac{1}{2}D_{\un a}F^{\un d\ov a\ov d}+D^{\un d}F_{\un a}{}^{\ov a\ov d}\}\big)+G^{\ov b}{}_{\ov d}{}^{\ov a}{}_{\un a}\big(-G_{\un b}{}^{\ov c\un d\ov d}{}_{\un c}+G_{\un c}{}^{\ov c\un d\ov d}{}_{\un b}+2G^{\un d\ov c}{}_{\un b}{}^{\ov d}{}_{\un c}%
-2G^{\un d\ov c}{}_{\un c}{}^{\ov d}{}_{\un b}\big)+G^{\ov a}{}_{\un b\ov d\un c}\big(G^{\ov d\ov c}{}_{\un a}{}^{\ov b\un d}-\tfrac{1}{2}G^{\un d\ov b\ov c\ov d}{}_{\un a}+\tfrac{1}{4}G_{\un a}{}^{\ov d\un d\ov b\ov c}-\tfrac{1}{2}G^{\un d\ov d}{}_{\un a}{}^{\ov b\ov c}\big)+G^{\ov b}{}_{\un c\ov d\un b}\big(-G^{\ov a\ov c}{}_{\un a}{}^{\ov d\un d}-G^{\ov a\ov d\un d\ov c}{}_{\un a}+\tilde G^{\ov d\ov c}{}_{\un a}{}^{\ov a\un d}-\tilde G^{\ov d\ov c\un d\ov a}{}_{\un a}\big)+G^{\ov c}{}_{\un c\ov d\un a}\big(\tfrac{3}{2}G^{\ov a\ov d}{}_{\un b}{}^{\ov b\un d}-G^{\ov a\ov d\un d\ov b}{}_{\un b}+\tilde G^{\ov d\ov b}{}_{\un b}{}^{\ov a\un d}-\tilde G^{\ov d\ov b\un d\ov a}{}_{\un b}\big)+G^{\ov c}{}_{\un c\ov d\un b}\big(\tfrac{1}{2}G_{\un a}{}^{\ov d\ov b\ov a\un d}-G^{\un d\ov d\ov b\ov a}{}_{\un a}+\tfrac{1}{2}G_{\un a}{}^{\ov a\un d\ov d\ov b}-G^{\un d\ov a}{}_{\un a}{}^{\ov d\ov b}\big)+G^{\ov c\un d}{}_{\ov d\un a}\big(2G^{\ov a\ov d}{}_{\un b}{}^{\ov b}{}_{\un c}-2G^{\ov a\ov d}{}_{\un c}{}^{\ov b}{}_{\un b}-\tfrac{3}{2}\tilde G^{\ov b\ov d}{}_{\un b}{}^{\ov a}{}_{\un c}+\tfrac{3}{2}\tilde G^{\ov b\ov d}{}_{\un c}{}^{\ov a}{}_{\un b}\big)+G^{\ov c\un d}{}_{\ov d\un b}\big(\tfrac{3}{2}G^{\ov a\ov b}{}_{\un a}{}^{\ov d}{}_{\un c}-2G^{\ov a\ov d}{}_{\un a}{}^{\ov b}{}_{\un c}+\tfrac{3}{2}\tilde G^{\ov b\ov d}{}_{\un a}{}^{\ov a}{}_{\un c}-\tfrac{3}{2}\tilde G^{\ov b\ov d}{}_{\un c}{}^{\ov a}{}_{\un a}\big)+G_{\un c}{}^{\un d}\big(\tfrac{1}{4}G^{\ov a\ov b}{}_{\un b}{}^{\ov c}{}_{\un a}+\tfrac{1}{4}G^{\ov a\ov c}{}_{\un a}{}^{\ov b}{}_{\un b}-\tfrac{1}{8}\tilde G^{\ov b\ov c}{}_{\un a}{}^{\ov a}{}_{\un b}+\tfrac{1}{8}\tilde G^{\ov b\ov c}{}_{\un b}{}^{\ov a}{}_{\un a}\big)+F_{\un b}{}^{\un d}{}_{\un e}\big(2D^{\ov a}F_{\un c}{}^{\ov b}{}_{\ov d}G^{\ov c\un e\ov d}{}_{\un a}%
-\tfrac{1}{2}D_{\ov d}F_{\un a}{}^{\ov b\ov c}G^{\ov a\un e\ov d}{}_{\un c}+\tfrac{1}{2}D_{\ov d}F_{\un c}{}^{\ov b\ov c}G^{\ov a\un e\ov d}{}_{\un a}\big)+F_{\un c}{}^{\un d}{}_{\un e}\big(-2D^{\ov a}F_{\un b}{}^{\ov b}{}_{\ov d}G^{\ov c\un e\ov d}{}_{\un a}+\tfrac{1}{2}D_{\ov d}F_{\un a}{}^{\ov b\ov c}G^{\ov a\un e\ov d}{}_{\un b}-\tfrac{1}{2}D_{\ov d}F_{\un b}{}^{\ov b\ov c}G^{\ov a\un e\ov d}{}_{\un a}\big)+G^{\ov a}{}_{\un a\ov d}{}^{\un d}\big(-G^{\ov d\ov c}{}_{\un b}{}^{\ov b}{}_{\un c}+\tfrac{1}{2}\tilde G^{\ov b\ov c}{}_{\un b}{}^{\ov d}{}_{\un c}-\tfrac{1}{2}\tilde G^{\ov b\ov c}{}_{\un c}{}^{\ov d}{}_{\un b}\big)+G^{\ov c}{}_{\un a\ov d\un b}\big(-G^{\ov a\ov b}{}_{\un c}{}^{\ov d\un d}-G^{\ov a\ov d\un d\ov b}{}_{\un c}-\tilde G^{\ov d\ov b\un d\ov a}{}_{\un c}\big)+G^{\ov c\un d}{}_{\ov d\un c}\big(-\tfrac{3}{2}G^{\ov a\ov b}{}_{\un a}{}^{\ov d}{}_{\un b}-\tfrac{3}{2}\tilde G^{\ov b\ov d}{}_{\un a}{}^{\ov a}{}_{\un b}+\tfrac{3}{2}\tilde G^{\ov b\ov d}{}_{\un b}{}^{\ov a}{}_{\un a}\big)+F_{\un c\ov d\ov e}\big(\tfrac{1}{4}D^{\ov a}F_{\un a}{}^{\ov b\ov c}G^{\ov d}{}_{\un b}{}^{\ov e\un d}+\tfrac{1}{4}D^{\ov a}F_{\un b}{}^{\ov b\ov c}G^{\ov d\un d\ov e}{}_{\un a}\big)+G^{\ov a\ov b\ov c}{}_{\ov d\un c}\big(-G^{\ov d}{}_{\un a\un b}{}^{\un d}+G^{\ov d}{}_{\un b\un a}{}^{\un d}\big)+G_{\ov d}{}^{\ov b\ov c\ov a}{}_{\un a}\big(-G^{\ov d}{}_{\un b\un c}{}^{\un d}+G^{\ov d}{}_{\un c\un b}{}^{\un d}\big)+G_{\ov d}{}^{\ov b\ov c\ov a}{}_{\un b}\big(G^{\ov d}{}_{\un a\un c}{}^{\un d}-G^{\ov d}{}_{\un c\un a}{}^{\un d}\big)+G_{\ov d}{}^{\ov b\ov c\ov a}{}_{\un c}\big(-G^{\ov d}{}_{\un a\un b}{}^{\un d}+G^{\ov d}{}_{\un b\un a}{}^{\un d}\big)+G_{\ov d}{}^{\ov c}{}_{\un a}{}^{\ov b}{}_{\un b}\big(-G^{\ov a}{}_{\un c}{}^{\ov d\un d}+G^{\ov a\un d\ov d}{}_{\un c}\big)+G_{\ov d}{}^{\ov c}{}_{\un a}{}^{\ov b}{}_{\un c}\big(G^{\ov a}{}_{\un b}{}^{\ov d\un d}%
-G^{\ov a\un d\ov d}{}_{\un b}\big)+G^{\ov a\un d}{}_{\ov d\un a}\big(-\tfrac{1}{2}\tilde G^{\ov b\ov c}{}_{\un b}{}^{\ov d}{}_{\un c}+\tfrac{1}{2}\tilde G^{\ov b\ov c}{}_{\un c}{}^{\ov d}{}_{\un b}\big)+G_{\un b}{}^{\un d}\big(-\tfrac{1}{4}G^{\ov a\ov c}{}_{\un a}{}^{\ov b}{}_{\un c}+\tfrac{1}{8}\tilde G^{\ov b\ov c}{}_{\un a}{}^{\ov a}{}_{\un c}\big)-G^{\ov a\ov b\ov c}{}_{\ov d\un b}G^{\ov d}{}_{\un c\un a}{}^{\un d}+G^{\ov a\ov b}{}_{\un b\ov d}{}^{\un d}G^{\ov c}{}_{\un a}{}^{\ov d}{}_{\un c}+2G^{\ov a}{}_{\ov d\un b}{}^{\ov c}{}_{\un a}G^{\ov b\un d\ov d}{}_{\un c}-\tfrac{3}{2}G^{\ov a}{}_{\ov d\un c}{}^{\ov b\un d}G^{\ov c}{}_{\un b}{}^{\ov d}{}_{\un a}-2G^{\ov a}{}_{\ov d\un c}{}^{\ov c}{}_{\un a}G^{\ov b\un d\ov d}{}_{\un b}-G_{\ov d}{}^{\ov b}{}_{\un b}{}^{\ov c}{}_{\un a}G^{\ov a}{}_{\un c}{}^{\ov d\un d}\big]$\allowbreak\ 
$+G_{\ov a\un a\ov b\un d}\big[F_{\ov c}{}^{\un d}{}_{\un e}\big(F_{\un b}{}^{\ov a}{}_{\ov d}\{-\tfrac{1}{2}D_{\un c}D^{\ov c}F^{\un e\ov b\ov d}+D^{\un e}D^{\ov c}F_{\un c}{}^{\ov b\ov d}\}+F_{\un c}{}^{\ov a}{}_{\ov d}\{\tfrac{1}{2}D_{\un b}D^{\ov c}F^{\un e\ov b\ov d}-D^{\un e}D^{\ov c}F_{\un b}{}^{\ov b\ov d}\}+D_{\ov d}F_{\un b}{}^{\ov a\ov b}\{-\tfrac{1}{2}D_{\un c}F^{\un e\ov c\ov d}+D^{\un e}F_{\un c}{}^{\ov c\ov d}\}+D_{\ov d}F_{\un c}{}^{\ov a\ov b}\{\tfrac{1}{2}D_{\un b}F^{\un e\ov c\ov d}-D^{\un e}F_{\un b}{}^{\ov c\ov d}\}-F_{\ov d\un b}{}^{\un e}D^{\ov d}D^{\ov c}F_{\un c}{}^{\ov a\ov b}+F_{\ov d\un c}{}^{\un e}D^{\ov d}D^{\ov c}F_{\un b}{}^{\ov a\ov b}+D^{\ov c}F_{\un b}{}^{\ov a}{}_{\ov d}D^{\un e}F_{\un c}{}^{\ov b\ov d}-D^{\ov c}F_{\un c}{}^{\ov a}{}_{\ov d}D^{\un e}F_{\un b}{}^{\ov b\ov d}\big)+D^{\ov a}F_{\un c\ov c\ov d}\big(-G^{\ov b\ov d}{}_{\un b}{}^{\ov c\un d}+G^{\ov b\ov d\un d\ov c}{}_{\un b}+\tfrac{1}{2}\tilde G^{\ov c\ov d}{}_{\un b}{}^{\ov b\un d}-\tfrac{1}{2}\tilde G^{\ov c\ov d\un d\ov b}{}_{\un b}-\tfrac{1}{4}G_{\un b}{}^{\ov c\ov d\ov b\un d}+\tfrac{1}{2}G^{\un d\ov c\ov d\ov b}{}_{\un b}-\tfrac{1}{4}G_{\un b}{}^{\ov b\un d\ov c\ov d}+\tfrac{1}{2}G^{\un d\ov b}{}_{\un b}{}^{\ov c\ov d}\big)+D_{\ov c}F_{\un c}{}^{\ov a}{}_{\ov d}\big(-\tfrac{1}{2}F^{\ov c}{}_{\un b\un e}D^{\un e}F^{\un d\ov b\ov d}+2G^{\ov c\ov b}{}_{\un b}{}^{\ov d\un d}-2G^{\ov c\ov d}{}_{\un b}{}^{\ov b\un d}+2G^{\ov c\ov d\un d\ov b}{}_{\un b}+\tilde G^{\ov b\ov d}{}_{\un b}{}^{\ov c\un d}+2G^{\un d\ov b\ov d\ov c}{}_{\un b}+G_{\un b}{}^{\ov c\un d\ov d\ov b}-G^{\un d\ov c}{}_{\un b}{}^{\ov d\ov b}\big)+D^{\ov a}F_{\un b\ov c\ov d}\big(-G^{\ov b\ov d\un d\ov c}{}_{\un c}-\tfrac{1}{2}\tilde G^{\ov c\ov d}{}_{\un c}{}^{\ov b\un d}+\tfrac{1}{2}\tilde G^{\ov c\ov d\un d\ov b}{}_{\un c}%
+\tfrac{1}{4}G_{\un c}{}^{\ov c\ov d\ov b\un d}-\tfrac{1}{2}G^{\un d\ov c\ov d\ov b}{}_{\un c}+\tfrac{1}{4}G_{\un c}{}^{\ov b\un d\ov c\ov d}-\tfrac{1}{2}G^{\un d\ov b}{}_{\un c}{}^{\ov c\ov d}\big)+D_{\ov c}F_{\un b}{}^{\ov a}{}_{\ov d}\big(\tfrac{1}{2}F^{\ov c}{}_{\un c\un e}D^{\un e}F^{\un d\ov b\ov d}+2G^{\ov c\ov d}{}_{\un c}{}^{\ov b\un d}-2G^{\ov c\ov d\un d\ov b}{}_{\un c}-2G^{\un d\ov b\ov d\ov c}{}_{\un c}-G_{\un c}{}^{\ov c\un d\ov d\ov b}+G^{\un d\ov c}{}_{\un c}{}^{\ov d\ov b}\big)+D^{\un d}F_{\un e}{}^{\ov b}{}_{\ov c}\big(-\tfrac{5}{4}G_{\un b}{}^{\ov c\un e\ov a}{}_{\un c}+\tfrac{5}{4}G_{\un c}{}^{\ov c\un e\ov a}{}_{\un b}+2G^{\un e\ov c}{}_{\un b}{}^{\ov a}{}_{\un c}-2G^{\un e\ov c}{}_{\un c}{}^{\ov a}{}_{\un b}\big)+G^{\ov a}{}_{\un b\ov c\un e}\big(-\tfrac{1}{4}D_{\un c}D^{\un d}F^{\un e\ov b\ov c}-\tfrac{1}{4}D_{\un c}D^{\un e}F^{\un d\ov b\ov c}-\tfrac{1}{2}D^{\un e}D_{\un c}F^{\un d\ov b\ov c}+D^{\un e}D^{\un d}F_{\un c}{}^{\ov b\ov c}\big)+G^{\ov a}{}_{\un c\ov c\un e}\big(\tfrac{1}{4}D_{\un b}D^{\un d}F^{\un e\ov b\ov c}+\tfrac{1}{4}D_{\un b}D^{\un e}F^{\un d\ov b\ov c}+\tfrac{1}{2}D^{\un e}D_{\un b}F^{\un d\ov b\ov c}-D^{\un e}D^{\un d}F_{\un b}{}^{\ov b\ov c}\big)+D^{\ov b}F_{\un b\ov c\ov d}\big(\tfrac{1}{2}\tilde G^{\ov c\ov d}{}_{\un c}{}^{\ov a\un d}+\tfrac{1}{2}\tilde G^{\ov c\ov d\un d\ov a}{}_{\un c}\big)+D^{\ov b}F_{\un c\ov c\ov d}\big(-G^{\ov a\ov d}{}_{\un b}{}^{\ov c\un d}-G^{\ov a\ov d\un d\ov c}{}_{\un b}\big)+D_{\un b}F_{\un e}{}^{\ov a\ov b}\big(\tfrac{1}{8}G_{\un c}{}^{\un d\un e}-\tfrac{1}{4}G^{\un d}{}_{\un c}{}^{\un e}\big)+D_{\un b}F_{\un e}{}^{\ov a}{}_{\ov c}\big(\tfrac{1}{2}G_{\un c}{}^{\ov b\un d\ov c\un e}-G^{\un d\ov b}{}_{\un c}{}^{\ov c\un e}\big)+D_{\un c}F_{\un e}{}^{\ov a\ov b}\big(-\tfrac{1}{8}G_{\un b}{}^{\un d\un e}%
+\tfrac{1}{4}G^{\un d}{}_{\un b}{}^{\un e}\big)+D_{\un c}F_{\un e}{}^{\ov a}{}_{\ov c}\big(-\tfrac{1}{2}G_{\un b}{}^{\ov b\un d\ov c\un e}+G^{\un d\ov b}{}_{\un b}{}^{\ov c\un e}\big)+D_{\un e}F_{\un b}{}^{\ov a\ov b}\big(-\tfrac{1}{4}G_{\un c}{}^{\un d\un e}+\tfrac{1}{2}G^{\un d}{}_{\un c}{}^{\un e}\big)+D_{\un e}F_{\un b}{}^{\ov a}{}_{\ov c}\big(-G_{\un c}{}^{\ov b\un d\ov c\un e}+2G^{\un d\ov b}{}_{\un c}{}^{\ov c\un e}\big)+D_{\un e}F_{\un c}{}^{\ov a\ov b}\big(\tfrac{1}{4}G_{\un b}{}^{\un d\un e}-\tfrac{1}{2}G^{\un d}{}_{\un b}{}^{\un e}\big)+D_{\un e}F_{\un c}{}^{\ov a}{}_{\ov c}\big(G_{\un b}{}^{\ov b\un d\ov c\un e}-2G^{\un d\ov b}{}_{\un b}{}^{\ov c\un e}\big)+D_{\un e}F^{\un d\ov b}{}_{\ov c}\big(-\tfrac{1}{2}G^{\un e\ov c}{}_{\un b}{}^{\ov a}{}_{\un c}+\tfrac{1}{2}G^{\un e\ov c}{}_{\un c}{}^{\ov a}{}_{\un b}\big)+D_{\ov c}F_{\un b}{}^{\ov b}{}_{\ov d}\big(-2G^{\ov c\ov d}{}_{\un c}{}^{\ov a\un d}-G^{\ov c\ov d\un d\ov a}{}_{\un c}\big)+D_{\ov c}F_{\un c}{}^{\ov b}{}_{\ov d}\big(2G^{\ov c\ov a}{}_{\un b}{}^{\ov d\un d}+\tilde G^{\ov a\ov d}{}_{\un b}{}^{\ov c\un d}\big)+D_{\ov c}F_{\ov d\un b}{}^{\un d}\big(-G^{\ov c\ov b\ov a\ov d}{}_{\un c}-G^{\ov d\ov b\ov a\ov c}{}_{\un c}\big)+D_{\ov c}F_{\ov d\un c}{}^{\un d}\big(-G^{\ov c\ov a\ov b\ov d}{}_{\un b}-G^{\ov d\ov a\ov b\ov c}{}_{\un b}\big)+G^{\ov a}{}_{\ov c\ov d\un b}\big(\tfrac{1}{2}D^{\ov d}D_{\un c}F^{\un d\ov b\ov c}-D^{\ov d}D^{\un d}F_{\un c}{}^{\ov b\ov c}\big)+G^{\ov a}{}_{\ov c\ov d\un c}\big(-\tfrac{1}{2}D^{\ov d}D_{\un b}F^{\un d\ov b\ov c}+D^{\ov d}D^{\un d}F_{\un b}{}^{\ov b\ov c}\big)+G_{\ov c\ov d}{}^{\ov a}{}_{\un b}\big(\tfrac{1}{4}D_{\un c}D^{\ov b}F^{\un d\ov c\ov d}-\tfrac{1}{2}D^{\un d}D^{\ov b}F_{\un c}{}^{\ov c\ov d}\big)+G_{\ov c\ov d}{}^{\ov a}{}_{\un c}\big(-\tfrac{1}{4}D_{\un b}D^{\ov b}F^{\un d\ov c\ov d}%
+\tfrac{1}{2}D^{\un d}D^{\ov b}F_{\un b}{}^{\ov c\ov d}\big)+G_{\ov c\un e\un b}{}^{\un d}\big(\tfrac{1}{2}D_{\un c}D^{\ov c}F^{\un e\ov a\ov b}-D^{\un e}D^{\ov c}F_{\un c}{}^{\ov a\ov b}\big)+G_{\ov c\un e\un c}{}^{\un d}\big(-\tfrac{1}{2}D_{\un b}D^{\ov c}F^{\un e\ov a\ov b}+D^{\un e}D^{\ov c}F_{\un b}{}^{\ov a\ov b}\big)-\tfrac{1}{2}D_{\un b}F_{\un e}{}^{\ov b}{}_{\ov c}G^{\un e\ov c\un d\ov a}{}_{\un c}+\tfrac{1}{2}D_{\un c}F_{\un e}{}^{\ov b}{}_{\ov c}G^{\un e\ov c\un d\ov a}{}_{\un b}+\tfrac{1}{2}D_{\ov c}F_{\un b}{}^{\ov a\ov b}G^{\ov c}{}_{\un c}{}^{\un d}-D_{\ov c}F_{\un b}{}^{\un d}{}_{\un e}G^{\ov c\ov a}{}_{\un c}{}^{\ov b\un e}-\tfrac{1}{2}D_{\ov c}F_{\un c}{}^{\ov a\ov b}G^{\ov c}{}_{\un b}{}^{\un d}+D_{\ov c}F_{\un c}{}^{\un d}{}_{\un e}G^{\ov c\ov a}{}_{\un b}{}^{\ov b\un e}\big]$\allowbreak\ 
$+G_{\ov a\un d\ov b\un e}\big[D_{\un a}F^{\un e\ov b}{}_{\ov c}\big(\tfrac{1}{2}G_{\un b}{}^{\ov a\un d\ov c}{}_{\un c}-\tfrac{1}{2}G_{\un c}{}^{\ov a\un d\ov c}{}_{\un b}-G^{\un d\ov a}{}_{\un b}{}^{\ov c}{}_{\un c}+G^{\un d\ov a}{}_{\un c}{}^{\ov c}{}_{\un b}\big)+D^{\un e}F_{\un a}{}^{\ov b}{}_{\ov c}\big(-G_{\un b}{}^{\ov a\un d\ov c}{}_{\un c}+G_{\un c}{}^{\ov a\un d\ov c}{}_{\un b}+2G^{\un d\ov a}{}_{\un b}{}^{\ov c}{}_{\un c}-2G^{\un d\ov a}{}_{\un c}{}^{\ov c}{}_{\un b}\big)+D_{\ov c}F_{\ov d\un a}{}^{\un d}\big(F^{\ov c}{}_{\un b}{}^{\un e}D^{\ov d}F_{\un c}{}^{\ov a\ov b}-F^{\ov c}{}_{\un c}{}^{\un e}D^{\ov d}F_{\un b}{}^{\ov a\ov b}+F^{\ov d}{}_{\un b}{}^{\un e}D^{\ov c}F_{\un c}{}^{\ov a\ov b}-F^{\ov d}{}_{\un c}{}^{\un e}D^{\ov c}F_{\un b}{}^{\ov a\ov b}\big)+G^{\ov a}{}_{\un b\ov c\un a}\big(\tfrac{1}{4}D_{\un c}D^{\un d}F^{\un e\ov b\ov c}-\tfrac{1}{2}D_{\un c}D^{\un e}F^{\un d\ov b\ov c}-\tfrac{1}{2}D^{\un d}D_{\un c}F^{\un e\ov b\ov c}+D^{\un d}D^{\un e}F_{\un c}{}^{\ov b\ov c}\big)+G^{\ov a}{}_{\un b\ov c\un c}\big(-\tfrac{1}{4}D_{\un a}D^{\un d}F^{\un e\ov b\ov c}+\tfrac{1}{2}D_{\un a}D^{\un e}F^{\un d\ov b\ov c}+\tfrac{1}{2}D^{\un d}D_{\un a}F^{\un e\ov b\ov c}-D^{\un d}D^{\un e}F_{\un a}{}^{\ov b\ov c}\big)+G^{\ov a}{}_{\un c\ov c\un a}\big(-\tfrac{1}{4}D_{\un b}D^{\un d}F^{\un e\ov b\ov c}+\tfrac{1}{2}D_{\un b}D^{\un e}F^{\un d\ov b\ov c}+\tfrac{1}{2}D^{\un d}D_{\un b}F^{\un e\ov b\ov c}-D^{\un d}D^{\un e}F_{\un b}{}^{\ov b\ov c}\big)+G^{\ov b}{}_{\un c\ov c\un b}\big(-\tfrac{1}{2}D_{\un a}D^{\un d}F^{\un e\ov a\ov c}+\tfrac{1}{4}D_{\un a}D^{\un e}F^{\un d\ov a\ov c}-\tfrac{1}{2}D^{\un e}D_{\un a}F^{\un d\ov a\ov c}+D^{\un e}D^{\un d}F_{\un a}{}^{\ov a\ov c}\big)+G_{\ov c\un b\un a}{}^{\un d}\big(\tfrac{1}{2}D^{\ov c}D_{\un c}F^{\un e\ov a\ov b}-D^{\ov c}D^{\un e}F_{\un c}{}^{\ov a\ov b}%
+\tfrac{1}{2}D_{\un c}D^{\ov c}F^{\un e\ov a\ov b}-D^{\un e}D^{\ov c}F_{\un c}{}^{\ov a\ov b}\big)+G_{\ov c\un b\un c}{}^{\un d}\big(-\tfrac{1}{2}D^{\ov c}D_{\un a}F^{\un e\ov a\ov b}+D^{\ov c}D^{\un e}F_{\un a}{}^{\ov a\ov b}-\tfrac{1}{2}D_{\un a}D^{\ov c}F^{\un e\ov a\ov b}+D^{\un e}D^{\ov c}F_{\un a}{}^{\ov a\ov b}\big)+G_{\ov c\un c\un a}{}^{\un d}\big(-\tfrac{1}{2}D^{\ov c}D_{\un b}F^{\un e\ov a\ov b}+D^{\ov c}D^{\un e}F_{\un b}{}^{\ov a\ov b}-\tfrac{1}{2}D_{\un b}D^{\ov c}F^{\un e\ov a\ov b}+D^{\un e}D^{\ov c}F_{\un b}{}^{\ov a\ov b}\big)+G_{\ov c\un c\un b}{}^{\un d}\big(\tfrac{1}{2}D^{\ov c}D_{\un a}F^{\un e\ov a\ov b}-D^{\ov c}D^{\un e}F_{\un a}{}^{\ov a\ov b}+\tfrac{1}{2}D_{\un a}D^{\ov c}F^{\un e\ov a\ov b}-D^{\un e}D^{\ov c}F_{\un a}{}^{\ov a\ov b}\big)+D_{\ov c}F_{\un b}{}^{\un d\un e}\big(G^{\ov c\ov b}{}_{\un a}{}^{\ov a}{}_{\un c}-\tfrac{1}{2}\tilde G^{\ov a\ov b}{}_{\un a}{}^{\ov c}{}_{\un c}+\tfrac{1}{2}\tilde G^{\ov a\ov b}{}_{\un c}{}^{\ov c}{}_{\un a}\big)+D_{\ov c}F_{\un c}{}^{\un d\un e}\big(-G^{\ov c\ov b}{}_{\un a}{}^{\ov a}{}_{\un b}+\tfrac{1}{2}\tilde G^{\ov a\ov b}{}_{\un a}{}^{\ov c}{}_{\un b}-\tfrac{1}{2}\tilde G^{\ov a\ov b}{}_{\un b}{}^{\ov c}{}_{\un a}\big)+D^{\ov a}F_{\un a\ov c\ov d}\big(-\tfrac{1}{2}F_{\un b}{}^{\un d\un e}D^{\ov b}F_{\un c}{}^{\ov c\ov d}+\tfrac{1}{2}F_{\un c}{}^{\un d\un e}D^{\ov b}F_{\un b}{}^{\ov c\ov d}\big)+D_{\un b}F^{\un e\ov b}{}_{\ov c}\big(\tfrac{1}{2}G_{\un c}{}^{\ov a\un d\ov c}{}_{\un a}-G^{\un d\ov a}{}_{\un c}{}^{\ov c}{}_{\un a}\big)+D^{\un e}F_{\un b}{}^{\ov b}{}_{\ov c}\big(-G_{\un c}{}^{\ov a\un d\ov c}{}_{\un a}+2G^{\un d\ov a}{}_{\un c}{}^{\ov c}{}_{\un a}\big)+D_{\ov c}F_{\un a}{}^{\un d\un e}\big(\tfrac{1}{2}\tilde G^{\ov a\ov b}{}_{\un b}{}^{\ov c}{}_{\un c}-\tfrac{1}{2}\tilde G^{\ov a\ov b}{}_{\un c}{}^{\ov c}{}_{\un b}\big)%
+G_{\ov c\un a\un b}{}^{\un d}\big(-\tfrac{1}{2}D^{\ov c}D_{\un c}F^{\un e\ov a\ov b}+D^{\ov c}D^{\un e}F_{\un c}{}^{\ov a\ov b}\big)+G_{\ov c\un a\un b}{}^{\un e}\big(\tfrac{1}{2}D_{\un c}D^{\ov c}F^{\un d\ov a\ov b}-D^{\un d}D^{\ov c}F_{\un c}{}^{\ov a\ov b}\big)+G_{\ov c\un a\un c}{}^{\un d}\big(\tfrac{1}{2}D^{\ov c}D_{\un b}F^{\un e\ov a\ov b}-D^{\ov c}D^{\un e}F_{\un b}{}^{\ov a\ov b}\big)+G_{\ov c\un a\un c}{}^{\un e}\big(-\tfrac{1}{2}D_{\un b}D^{\ov c}F^{\un d\ov a\ov b}+D^{\un d}D^{\ov c}F_{\un b}{}^{\ov a\ov b}\big)\big]$\allowbreak\ 
$+D_{\un d}F_{\un e\ov a\ov b}\big[G^{\ov a}{}_{\un b\ov c\un c}\big(\tfrac{1}{2}G_{\un a}{}^{\ov b\un d\ov c\un e}-\tfrac{3}{4}G_{\un a}{}^{\ov b\un e\ov c\un d}+\tfrac{1}{4}G_{\un a}{}^{\ov c\un d\ov b\un e}-\tfrac{1}{2}G_{\un a}{}^{\ov c\un e\ov b\un d}-\tfrac{1}{2}G^{\un d\ov c}{}_{\un a}{}^{\ov b\un e}+G^{\un e\ov b}{}_{\un a}{}^{\ov c\un d}+G^{\un e\ov c}{}_{\un a}{}^{\ov b\un d}\big)+G^{\ov b}{}_{\un c\ov c\un b}\big(\tfrac{1}{2}G_{\un a}{}^{\ov a\un d\ov c\un e}-\tfrac{3}{4}G_{\un a}{}^{\ov a\un e\ov c\un d}+\tfrac{1}{4}G_{\un a}{}^{\ov c\un d\ov a\un e}-\tfrac{1}{2}G_{\un a}{}^{\ov c\un e\ov a\un d}-\tfrac{1}{2}G^{\un d\ov c}{}_{\un a}{}^{\ov a\un e}+G^{\un e\ov a}{}_{\un a}{}^{\ov c\un d}+G^{\un e\ov c}{}_{\un a}{}^{\ov a\un d}\big)+G^{\ov b}{}_{\un a\ov c\un b}\big(-\tfrac{1}{2}G_{\un c}{}^{\ov a\un d\ov c\un e}-\tfrac{1}{4}G_{\un c}{}^{\ov c\un d\ov a\un e}+\tfrac{1}{2}G_{\un c}{}^{\ov c\un e\ov a\un d}+\tfrac{1}{2}G^{\un d\ov c}{}_{\un c}{}^{\ov a\un e}-G^{\un e\ov c}{}_{\un c}{}^{\ov a\un d}\big)+G^{\ov b}{}_{\un a\ov c\un c}\big(\tfrac{1}{2}G_{\un b}{}^{\ov a\un d\ov c\un e}+\tfrac{1}{4}G_{\un b}{}^{\ov c\un d\ov a\un e}-\tfrac{1}{2}G_{\un b}{}^{\ov c\un e\ov a\un d}-\tfrac{1}{2}G^{\un d\ov c}{}_{\un b}{}^{\ov a\un e}+G^{\un e\ov c}{}_{\un b}{}^{\ov a\un d}\big)+G^{\ov b}{}_{\un b\ov c\un a}\big(\tfrac{1}{4}G_{\un c}{}^{\ov c\un d\ov a\un e}-\tfrac{1}{2}G_{\un c}{}^{\ov c\un e\ov a\un d}-\tfrac{1}{2}G^{\un d\ov c}{}_{\un c}{}^{\ov a\un e}+G^{\un e\ov c}{}_{\un c}{}^{\ov a\un d}\big)+G^{\ov b}{}_{\un c\ov c\un a}\big(-\tfrac{1}{4}G_{\un b}{}^{\ov c\un d\ov a\un e}+\tfrac{1}{2}G_{\un b}{}^{\ov c\un e\ov a\un d}+\tfrac{1}{2}G^{\un d\ov c}{}_{\un b}{}^{\ov a\un e}-G^{\un e\ov c}{}_{\un b}{}^{\ov a\un d}\big)+F_{\ov c\un a}{}^{\un d}\big(\tfrac{1}{2}D^{\ov c}F_{\un b}{}^{\ov b}{}_{\ov d}G^{\ov a\un e\ov d}{}_{\un c}%
-\tfrac{1}{2}D^{\ov c}F_{\un c}{}^{\ov b}{}_{\ov d}G^{\ov a\un e\ov d}{}_{\un b}\big)+G_{\ov c}{}^{\ov b}{}_{\un a}{}^{\ov a\un d}\big(-2G^{\ov c}{}_{\un b\un c}{}^{\un e}+2G^{\ov c}{}_{\un c\un b}{}^{\un e}\big)+G_{\ov c}{}^{\ov b}{}_{\un a}{}^{\ov a\un e}\big(\tfrac{1}{2}G^{\ov c}{}_{\un b\un c}{}^{\un d}-\tfrac{1}{2}G^{\ov c}{}_{\un c\un b}{}^{\un d}\big)+G_{\ov c}{}^{\ov b}{}_{\un b}{}^{\ov a\un d}\big(2G^{\ov c}{}_{\un a\un c}{}^{\un e}-2G^{\ov c}{}_{\un c\un a}{}^{\un e}\big)+G_{\ov c}{}^{\ov b}{}_{\un b}{}^{\ov a\un e}\big(-\tfrac{1}{2}G^{\ov c}{}_{\un a\un c}{}^{\un d}+\tfrac{1}{2}G^{\ov c}{}_{\un c\un a}{}^{\un d}\big)+G_{\ov c}{}^{\ov b}{}_{\un c}{}^{\ov a\un d}\big(-2G^{\ov c}{}_{\un a\un b}{}^{\un e}+2G^{\ov c}{}_{\un b\un a}{}^{\un e}\big)+G_{\ov c}{}^{\ov b}{}_{\un c}{}^{\ov a\un e}\big(\tfrac{1}{2}G^{\ov c}{}_{\un a\un b}{}^{\un d}-\tfrac{1}{2}G^{\ov c}{}_{\un b\un a}{}^{\un d}\big)+G^{\ov a}{}_{\un a\ov c\un b}\big(-\tfrac{3}{4}G_{\un c}{}^{\ov b\un e\ov c\un d}+G^{\un e\ov b}{}_{\un c}{}^{\ov c\un d}\big)+G^{\ov a}{}_{\un a\ov c\un c}\big(\tfrac{3}{4}G_{\un b}{}^{\ov b\un e\ov c\un d}-G^{\un e\ov b}{}_{\un b}{}^{\ov c\un d}\big)+G^{\ov a}{}_{\un b\ov c\un a}\big(\tfrac{3}{4}G_{\un c}{}^{\ov b\un e\ov c\un d}-G^{\un e\ov b}{}_{\un c}{}^{\ov c\un d}\big)+G^{\ov a}{}_{\un c\ov c\un a}\big(-\tfrac{3}{4}G_{\un b}{}^{\ov b\un e\ov c\un d}+G^{\un e\ov b}{}_{\un b}{}^{\ov c\un d}\big)+G_{\ov c}{}^{\un d}{}_{\un a}{}^{\un e}\big(-G^{\ov c\ov b}{}_{\un b}{}^{\ov a}{}_{\un c}+G^{\ov c\ov b}{}_{\un c}{}^{\ov a}{}_{\un b}\big)+G_{\ov c}{}^{\un d}{}_{\un b}{}^{\un e}\big(G^{\ov c\ov a}{}_{\un c}{}^{\ov b}{}_{\un a}+G^{\ov c\ov b}{}_{\un a}{}^{\ov a}{}_{\un c}\big)+G_{\ov c}{}^{\un d}{}_{\un c}{}^{\un e}\big(-G^{\ov c\ov a}{}_{\un b}{}^{\ov b}{}_{\un a}-G^{\ov c\ov b}{}_{\un a}{}^{\ov a}{}_{\un b}\big)\big]$\allowbreak\ 
$+G_{\ov a\ov b\ov c\un a}\big[G^{\ov a}{}_{\un b\ov d\un d}\big(\tfrac{1}{2}D^{\ov c}D_{\un c}F^{\un d\ov b\ov d}-D^{\ov c}D^{\un d}F_{\un c}{}^{\ov b\ov d}+\tfrac{1}{2}D_{\un c}D^{\ov c}F^{\un d\ov b\ov d}-D^{\un d}D^{\ov c}F_{\un c}{}^{\ov b\ov d}\big)+G^{\ov a}{}_{\un c\ov d\un d}\big(-\tfrac{1}{2}D^{\ov c}D_{\un b}F^{\un d\ov b\ov d}+D^{\ov c}D^{\un d}F_{\un b}{}^{\ov b\ov d}-\tfrac{1}{2}D_{\un b}D^{\ov c}F^{\un d\ov b\ov d}+D^{\un d}D^{\ov c}F_{\un b}{}^{\ov b\ov d}\big)+D^{\ov a}F_{\un b\ov d\ov e}\big(\tfrac{1}{2}G^{\ov b\ov d\ov e\ov c}{}_{\un c}+\tfrac{1}{2}G^{\ov c\ov d\ov e\ov b}{}_{\un c}\big)+D^{\ov a}F_{\un c\ov d\ov e}\big(-\tfrac{1}{2}G^{\ov b\ov d\ov e\ov c}{}_{\un b}-\tfrac{1}{2}G^{\ov c\ov d\ov e\ov b}{}_{\un b}\big)+D_{\un b}F_{\un d}{}^{\ov b}{}_{\ov d}\big(-G^{\ov c\ov a}{}_{\un c}{}^{\ov d\un d}-G^{\ov c\ov d\un d\ov a}{}_{\un c}\big)+D_{\un b}F_{\un d}{}^{\ov c}{}_{\ov d}\big(-\tfrac{1}{2}G^{\ov d\ov b\un d\ov a}{}_{\un c}-\tfrac{1}{4}\tilde G^{\ov a\ov b}{}_{\un c}{}^{\ov d\un d}\big)+D_{\un c}F_{\un d}{}^{\ov b}{}_{\ov d}\big(G^{\ov c\ov a}{}_{\un b}{}^{\ov d\un d}+G^{\ov c\ov d\un d\ov a}{}_{\un b}\big)+D_{\un c}F_{\un d}{}^{\ov c}{}_{\ov d}\big(\tfrac{1}{2}G^{\ov d\ov b\un d\ov a}{}_{\un b}+\tfrac{1}{4}\tilde G^{\ov a\ov b}{}_{\un b}{}^{\ov d\un d}\big)+D_{\un d}F_{\un b}{}^{\ov b}{}_{\ov d}\big(2G^{\ov c\ov a}{}_{\un c}{}^{\ov d\un d}+2G^{\ov c\ov d\un d\ov a}{}_{\un c}\big)+D_{\un d}F_{\un b}{}^{\ov c}{}_{\ov d}\big(G^{\ov d\ov b\un d\ov a}{}_{\un c}+\tfrac{1}{2}\tilde G^{\ov a\ov b}{}_{\un c}{}^{\ov d\un d}\big)+D_{\un d}F_{\un c}{}^{\ov b}{}_{\ov d}\big(-2G^{\ov c\ov a}{}_{\un b}{}^{\ov d\un d}-2G^{\ov c\ov d\un d\ov a}{}_{\un b}\big)+D_{\un d}F_{\un c}{}^{\ov c}{}_{\ov d}\big(-G^{\ov d\ov b\un d\ov a}{}_{\un b}-\tfrac{1}{2}\tilde G^{\ov a\ov b}{}_{\un b}{}^{\ov d\un d}\big)%
+D_{\ov d}F_{\un b}{}^{\ov a}{}_{\ov e}\big(-2G^{\ov c\ov e\ov b\ov d}{}_{\un c}-2G^{\ov d\ov e\ov b\ov c}{}_{\un c}\big)+D_{\ov d}F_{\un b}{}^{\ov c}{}_{\ov e}\big(-\tfrac{1}{2}G^{\ov d\ov a\ov b\ov e}{}_{\un c}-\tfrac{1}{2}G^{\ov e\ov a\ov b\ov d}{}_{\un c}\big)+D_{\ov d}F_{\un c}{}^{\ov a}{}_{\ov e}\big(2G^{\ov c\ov e\ov b\ov d}{}_{\un b}+2G^{\ov d\ov e\ov b\ov c}{}_{\un b}\big)+D_{\ov d}F_{\un c}{}^{\ov c}{}_{\ov e}\big(\tfrac{1}{2}G^{\ov d\ov a\ov b\ov e}{}_{\un b}+\tfrac{1}{2}G^{\ov e\ov a\ov b\ov d}{}_{\un b}\big)+G^{\ov a}{}_{\ov d\ov e\un b}\big(D^{\ov c}D^{\ov e}F_{\un c}{}^{\ov b\ov d}+D^{\ov e}D^{\ov c}F_{\un c}{}^{\ov b\ov d}\big)+G^{\ov a}{}_{\ov d\ov e\un c}\big(-D^{\ov c}D^{\ov e}F_{\un b}{}^{\ov b\ov d}-D^{\ov e}D^{\ov c}F_{\un b}{}^{\ov b\ov d}\big)+G_{\ov d}{}^{\ov a}{}_{\un b}{}^{\ov b}{}_{\un d}\big(D^{\ov c}F^{\ov d}{}_{\un c}{}^{\un d}+D^{\ov d}F^{\ov c}{}_{\un c}{}^{\un d}\big)+G_{\ov d}{}^{\ov a}{}_{\un c}{}^{\ov b}{}_{\un d}\big(-D^{\ov c}F^{\ov d}{}_{\un b}{}^{\un d}-D^{\ov d}F^{\ov c}{}_{\un b}{}^{\un d}\big)+G^{\ov c}{}_{\un b\un d}\big(-\tfrac{1}{8}D_{\un c}F^{\un d\ov a\ov b}+\tfrac{1}{4}D^{\un d}F_{\un c}{}^{\ov a\ov b}\big)+G^{\ov c}{}_{\un c\un d}\big(\tfrac{1}{8}D_{\un b}F^{\un d\ov a\ov b}-\tfrac{1}{4}D^{\un d}F_{\un b}{}^{\ov a\ov b}\big)-\tfrac{1}{2}D^{\ov c}F^{\ov b}{}_{\un b\un d}G^{\ov a}{}_{\un c}{}^{\un d}+\tfrac{1}{2}D^{\ov c}F^{\ov b}{}_{\un c\un d}G^{\ov a}{}_{\un b}{}^{\un d}-\tfrac{1}{2}D^{\ov c}D^{\ov b}F_{\un b\ov d\ov e}G^{\ov d\ov e\ov a}{}_{\un c}+\tfrac{1}{2}D^{\ov c}D^{\ov b}F_{\un c\ov d\ov e}G^{\ov d\ov e\ov a}{}_{\un b}+\tfrac{1}{2}D_{\ov d}D_{\ov e}F_{\un b}{}^{\ov a\ov b}G^{\ov c\ov e\ov d}{}_{\un c}-\tfrac{1}{2}D_{\ov d}D_{\ov e}F_{\un c}{}^{\ov a\ov b}G^{\ov c\ov e\ov d}{}_{\un b}\big]$\allowbreak\ 
$+G_{\ov a\un b\ov b\un d}\big[D^{\ov a}F_{\un c\ov c\ov d}\big(G^{\ov b\ov c\un d\ov d}{}_{\un a}+G^{\ov b\ov d}{}_{\un a}{}^{\ov c\un d}-\tfrac{1}{2}\tilde G^{\ov c\ov d}{}_{\un a}{}^{\ov b\un d}+\tfrac{1}{4}G_{\un a}{}^{\ov c\ov d\ov b\un d}-\tfrac{1}{2}G^{\un d\ov c\ov d\ov b}{}_{\un a}+\tfrac{1}{4}G_{\un a}{}^{\ov b\un d\ov c\ov d}-\tfrac{1}{2}G^{\un d\ov b}{}_{\un a}{}^{\ov c\ov d}\big)+D^{\ov a}F_{\un a\ov c\ov d}\big(\tfrac{1}{2}\tilde G^{\ov c\ov d}{}_{\un c}{}^{\ov b\un d}-\tfrac{1}{2}\tilde G^{\ov c\ov d\un d\ov b}{}_{\un c}-\tfrac{1}{4}G_{\un c}{}^{\ov c\ov d\ov b\un d}+\tfrac{1}{2}G^{\un d\ov c\ov d\ov b}{}_{\un c}-\tfrac{1}{4}G_{\un c}{}^{\ov b\un d\ov c\ov d}+\tfrac{1}{2}G^{\un d\ov b}{}_{\un c}{}^{\ov c\ov d}\big)+D_{\ov c}F_{\un c}{}^{\ov a}{}_{\ov d}\big(F^{\ov c\un d}{}_{\un e}D^{\un e}F_{\un a}{}^{\ov b\ov d}+2G^{\ov c\ov d}{}_{\un a}{}^{\ov b\un d}-2G^{\ov c\ov d\un d\ov b}{}_{\un a}-\tilde G^{\ov b\ov d}{}_{\un a}{}^{\ov c\un d}-2G^{\un d\ov b\ov d\ov c}{}_{\un a}-G^{\un d\ov c}{}_{\un a}{}^{\ov b\ov d}\big)+F_{\ov c}{}^{\un d}{}_{\un e}\big(D_{\ov d}F_{\un c}{}^{\ov a\ov b}\{-\tfrac{1}{2}D_{\un a}F^{\un e\ov c\ov d}+D^{\un e}F_{\un a}{}^{\ov c\ov d}\}-F_{\ov d\un c}{}^{\un e}D^{\ov d}D^{\ov c}F_{\un a}{}^{\ov a\ov b}\big)+D_{\ov c}F_{\un c}{}^{\ov b}{}_{\ov d}\big(-2G^{\ov c\ov a\un d\ov d}{}_{\un a}-2G^{\ov c\ov d}{}_{\un a}{}^{\ov a\un d}-\tilde G^{\ov a\ov d}{}_{\un a}{}^{\ov c\un d}\big)+D^{\ov b}F_{\un a\ov c\ov d}\big(-\tfrac{1}{2}\tilde G^{\ov c\ov d}{}_{\un c}{}^{\ov a\un d}-\tfrac{1}{2}\tilde G^{\ov c\ov d\un d\ov a}{}_{\un c}\big)+D^{\ov b}F_{\un c\ov c\ov d}\big(-G^{\ov a\ov c\un d\ov d}{}_{\un a}+G^{\ov a\ov d}{}_{\un a}{}^{\ov c\un d}\big)+D_{\un a}F_{\un e}{}^{\ov a}{}_{\ov c}\big(-\tfrac{1}{2}G_{\un c}{}^{\ov b\un d\ov c\un e}+G^{\un d\ov b}{}_{\un c}{}^{\ov c\un e}\big)%
+D_{\un c}F_{\un e}{}^{\ov a\ov b}\big(\tfrac{1}{8}G_{\un a}{}^{\un d\un e}-\tfrac{1}{4}G^{\un d}{}_{\un a}{}^{\un e}\big)+D_{\un e}F_{\un a}{}^{\ov a}{}_{\ov c}\big(G_{\un c}{}^{\ov b\un d\ov c\un e}-2G^{\un d\ov b}{}_{\un c}{}^{\ov c\un e}\big)+D_{\un e}F_{\un c}{}^{\ov a\ov b}\big(-\tfrac{1}{4}G_{\un a}{}^{\un d\un e}+\tfrac{1}{2}G^{\un d}{}_{\un a}{}^{\un e}\big)+D_{\ov c}F_{\ov d\un a}{}^{\un d}\big(-G^{\ov c\ov a\ov b\ov d}{}_{\un c}-G^{\ov d\ov a\ov b\ov c}{}_{\un c}\big)+D_{\ov c}F_{\ov d\un c}{}^{\un d}\big(G^{\ov c\ov a\ov b\ov d}{}_{\un a}+G^{\ov d\ov a\ov b\ov c}{}_{\un a}\big)+G_{\ov c\un e\un a}{}^{\un d}\big(-\tfrac{1}{2}D_{\un c}D^{\ov c}F^{\un e\ov a\ov b}+D^{\un e}D^{\ov c}F_{\un c}{}^{\ov a\ov b}\big)+G_{\ov c\un e\un c}{}^{\un d}\big(\tfrac{1}{2}D_{\un a}D^{\ov c}F^{\un e\ov a\ov b}-D^{\un e}D^{\ov c}F_{\un a}{}^{\ov a\ov b}\big)+D_{\ov c}F_{\un a}{}^{\un d}{}_{\un e}G^{\ov c\ov a}{}_{\un c}{}^{\ov b\un e}+\tfrac{1}{2}D_{\ov c}F_{\un c}{}^{\ov a\ov b}G^{\ov c}{}_{\un a}{}^{\un d}\big]$\allowbreak\ 
$+G_{\ov a\un c\ov b\un d}\big[D^{\ov a}F_{\un b\ov c\ov d}\big(-G^{\ov b\ov c\un d\ov d}{}_{\un a}-G^{\ov b\ov d}{}_{\un a}{}^{\ov c\un d}+\tfrac{1}{2}\tilde G^{\ov c\ov d}{}_{\un a}{}^{\ov b\un d}-\tfrac{1}{4}G_{\un a}{}^{\ov c\ov d\ov b\un d}+\tfrac{1}{2}G^{\un d\ov c\ov d\ov b}{}_{\un a}-\tfrac{1}{4}G_{\un a}{}^{\ov b\un d\ov c\ov d}+\tfrac{1}{2}G^{\un d\ov b}{}_{\un a}{}^{\ov c\ov d}\big)+D^{\ov a}F_{\un a\ov c\ov d}\big(-\tfrac{1}{2}\tilde G^{\ov c\ov d}{}_{\un b}{}^{\ov b\un d}+\tfrac{1}{2}\tilde G^{\ov c\ov d\un d\ov b}{}_{\un b}+\tfrac{1}{4}G_{\un b}{}^{\ov c\ov d\ov b\un d}-\tfrac{1}{2}G^{\un d\ov c\ov d\ov b}{}_{\un b}+\tfrac{1}{4}G_{\un b}{}^{\ov b\un d\ov c\ov d}-\tfrac{1}{2}G^{\un d\ov b}{}_{\un b}{}^{\ov c\ov d}\big)+D_{\ov c}F_{\un b}{}^{\ov a}{}_{\ov d}\big(-F^{\ov c\un d}{}_{\un e}D^{\un e}F_{\un a}{}^{\ov b\ov d}-2G^{\ov c\ov d}{}_{\un a}{}^{\ov b\un d}+2G^{\ov c\ov d\un d\ov b}{}_{\un a}+\tilde G^{\ov b\ov d}{}_{\un a}{}^{\ov c\un d}+2G^{\un d\ov b\ov d\ov c}{}_{\un a}+G^{\un d\ov c}{}_{\un a}{}^{\ov b\ov d}\big)+F_{\ov c}{}^{\un d}{}_{\un e}\big(D_{\ov d}F_{\un b}{}^{\ov a\ov b}\{\tfrac{1}{2}D_{\un a}F^{\un e\ov c\ov d}-D^{\un e}F_{\un a}{}^{\ov c\ov d}\}+F_{\ov d\un b}{}^{\un e}D^{\ov d}D^{\ov c}F_{\un a}{}^{\ov a\ov b}\big)+D_{\ov c}F_{\un b}{}^{\ov b}{}_{\ov d}\big(2G^{\ov c\ov a\un d\ov d}{}_{\un a}+2G^{\ov c\ov d}{}_{\un a}{}^{\ov a\un d}+\tilde G^{\ov a\ov d}{}_{\un a}{}^{\ov c\un d}\big)+D^{\ov b}F_{\un a\ov c\ov d}\big(\tfrac{1}{2}\tilde G^{\ov c\ov d}{}_{\un b}{}^{\ov a\un d}+\tfrac{1}{2}\tilde G^{\ov c\ov d\un d\ov a}{}_{\un b}\big)+D_{\un a}F_{\un e}{}^{\ov a}{}_{\ov c}\big(\tfrac{1}{2}G_{\un b}{}^{\ov b\un d\ov c\un e}-G^{\un d\ov b}{}_{\un b}{}^{\ov c\un e}\big)+D_{\un b}F_{\un e}{}^{\ov a\ov b}\big(-\tfrac{1}{8}G_{\un a}{}^{\un d\un e}%
+\tfrac{1}{4}G^{\un d}{}_{\un a}{}^{\un e}\big)+D_{\un e}F_{\un a}{}^{\ov a}{}_{\ov c}\big(-G_{\un b}{}^{\ov b\un d\ov c\un e}+2G^{\un d\ov b}{}_{\un b}{}^{\ov c\un e}\big)+D_{\un e}F_{\un b}{}^{\ov a\ov b}\big(\tfrac{1}{4}G_{\un a}{}^{\un d\un e}-\tfrac{1}{2}G^{\un d}{}_{\un a}{}^{\un e}\big)+D_{\ov c}F_{\ov d\un a}{}^{\un d}\big(G^{\ov c\ov a\ov b\ov d}{}_{\un b}+G^{\ov d\ov a\ov b\ov c}{}_{\un b}\big)+D_{\ov c}F_{\ov d\un b}{}^{\un d}\big(-G^{\ov c\ov a\ov b\ov d}{}_{\un a}-G^{\ov d\ov a\ov b\ov c}{}_{\un a}\big)+G_{\ov c\un e\un a}{}^{\un d}\big(\tfrac{1}{2}D_{\un b}D^{\ov c}F^{\un e\ov a\ov b}-D^{\un e}D^{\ov c}F_{\un b}{}^{\ov a\ov b}\big)+G_{\ov c\un e\un b}{}^{\un d}\big(-\tfrac{1}{2}D_{\un a}D^{\ov c}F^{\un e\ov a\ov b}+D^{\un e}D^{\ov c}F_{\un a}{}^{\ov a\ov b}\big)-D^{\ov b}F_{\un b\ov c\ov d}G^{\ov a\ov d}{}_{\un a}{}^{\ov c\un d}-D_{\ov c}F_{\un a}{}^{\un d}{}_{\un e}G^{\ov c\ov a}{}_{\un b}{}^{\ov b\un e}-\tfrac{1}{2}D_{\ov c}F_{\un b}{}^{\ov a\ov b}G^{\ov c}{}_{\un a}{}^{\un d}\big]$\allowbreak\ 
$+G_{\ov a\ov b\ov c\un d}\big[F_{\ov d\un a}{}^{\un d}\big(F_{\un b}{}^{\ov a}{}_{\ov e}D^{\ov d}D^{\ov c}F_{\un c}{}^{\ov b\ov e}-F_{\un c}{}^{\ov a}{}_{\ov e}D^{\ov d}D^{\ov c}F_{\un b}{}^{\ov b\ov e}-D^{\ov c}F_{\un b}{}^{\ov b}{}_{\ov e}D^{\ov d}F_{\un c}{}^{\ov a\ov e}+D^{\ov c}F_{\un c}{}^{\ov b}{}_{\ov e}D^{\ov d}F_{\un b}{}^{\ov a\ov e}-\tfrac{1}{2}D^{\ov d}F_{\un b}{}^{\ov c}{}_{\ov e}D^{\ov e}F_{\un c}{}^{\ov a\ov b}+\tfrac{1}{2}D^{\ov d}F_{\un c}{}^{\ov c}{}_{\ov e}D^{\ov e}F_{\un b}{}^{\ov a\ov b}\big)+D_{\un b}F^{\un d\ov c}{}_{\ov d}\big(-\tfrac{1}{2}G^{\ov d\ov b}{}_{\un a}{}^{\ov a}{}_{\un c}-\tfrac{1}{4}\tilde G^{\ov a\ov b}{}_{\un c}{}^{\ov d}{}_{\un a}\big)+D_{\un c}F^{\un d\ov c}{}_{\ov d}\big(\tfrac{1}{2}G^{\ov d\ov b}{}_{\un a}{}^{\ov a}{}_{\un b}+\tfrac{1}{4}\tilde G^{\ov a\ov b}{}_{\un b}{}^{\ov d}{}_{\un a}\big)+D^{\un d}F_{\un b}{}^{\ov c}{}_{\ov d}\big(G^{\ov d\ov b}{}_{\un a}{}^{\ov a}{}_{\un c}+\tfrac{1}{2}\tilde G^{\ov a\ov b}{}_{\un c}{}^{\ov d}{}_{\un a}\big)+D^{\un d}F_{\un c}{}^{\ov c}{}_{\ov d}\big(-G^{\ov d\ov b}{}_{\un a}{}^{\ov a}{}_{\un b}-\tfrac{1}{2}\tilde G^{\ov a\ov b}{}_{\un b}{}^{\ov d}{}_{\un a}\big)+D_{\un a}D_{\ov d}F^{\un d\ov a\ov b}\big(\tfrac{1}{4}G^{\ov c}{}_{\un b}{}^{\ov d}{}_{\un c}-\tfrac{1}{4}G^{\ov c}{}_{\un c}{}^{\ov d}{}_{\un b}\big)+D^{\un d}D_{\ov d}F_{\un a}{}^{\ov a\ov b}\big(-\tfrac{1}{2}G^{\ov c}{}_{\un b}{}^{\ov d}{}_{\un c}+\tfrac{1}{2}G^{\ov c}{}_{\un c}{}^{\ov d}{}_{\un b}\big)+D_{\ov d}D^{\ov c}F_{\un a}{}^{\ov a\ov b}\big(-\tfrac{1}{2}G^{\ov d}{}_{\un b\un c}{}^{\un d}+\tfrac{1}{2}G^{\ov d}{}_{\un c\un b}{}^{\un d}\big)+D_{\ov d}D^{\ov c}F_{\un b}{}^{\ov a\ov b}\big(\tfrac{1}{2}G^{\ov d}{}_{\un a\un c}{}^{\un d}-\tfrac{1}{2}G^{\ov d}{}_{\un c\un a}{}^{\un d}\big)+D_{\ov d}D^{\ov c}F_{\un c}{}^{\ov a\ov b}\big(-\tfrac{1}{2}G^{\ov d}{}_{\un a\un b}{}^{\un d}%
+\tfrac{1}{2}G^{\ov d}{}_{\un b\un a}{}^{\un d}\big)+G^{\ov a}{}_{\un b\ov d\un a}\big(\tfrac{1}{2}D_{\un c}D^{\ov c}F^{\un d\ov b\ov d}-D^{\un d}D^{\ov c}F_{\un c}{}^{\ov b\ov d}\big)+G^{\ov a}{}_{\un b\ov d\un c}\big(-\tfrac{1}{2}D_{\un a}D^{\ov c}F^{\un d\ov b\ov d}+D^{\un d}D^{\ov c}F_{\un a}{}^{\ov b\ov d}\big)+G^{\ov a}{}_{\un c\ov d\un a}\big(-\tfrac{1}{2}D_{\un b}D^{\ov c}F^{\un d\ov b\ov d}+D^{\un d}D^{\ov c}F_{\un b}{}^{\ov b\ov d}\big)+G^{\ov b}{}_{\un c\ov d\un b}\big(-\tfrac{1}{2}D_{\un a}D^{\ov c}F^{\un d\ov a\ov d}+D^{\un d}D^{\ov c}F_{\un a}{}^{\ov a\ov d}\big)+G^{\ov c}{}_{\un b\ov d\un a}\big(-\tfrac{1}{4}D_{\un c}D^{\ov d}F^{\un d\ov a\ov b}+\tfrac{1}{2}D^{\un d}D^{\ov d}F_{\un c}{}^{\ov a\ov b}\big)+G^{\ov c}{}_{\un c\ov d\un a}\big(\tfrac{1}{4}D_{\un b}D^{\ov d}F^{\un d\ov a\ov b}-\tfrac{1}{2}D^{\un d}D^{\ov d}F_{\un b}{}^{\ov a\ov b}\big)+D^{\un d}F_{\un b}{}^{\ov b}{}_{\ov d}G^{\ov c\ov a}{}_{\un c}{}^{\ov d}{}_{\un a}-D^{\un d}F_{\un c}{}^{\ov b}{}_{\ov d}G^{\ov c\ov a}{}_{\un b}{}^{\ov d}{}_{\un a}\big]$\allowbreak\ 
$+G_{\ov a\ov b\un a\ov c\un d}\big[F^{\ov a}{}_{\un b\un e}\big(-F_{\ov d}{}^{\un d\un e}D^{\ov d}F_{\un c}{}^{\ov b\ov c}+G_{\un c}{}^{\ov c\un d\ov b\un e}-2G^{\un d\ov c}{}_{\un c}{}^{\ov b\un e}-\tfrac{1}{2}G^{\un e\ov c\un d\ov b}{}_{\un c}\big)+F^{\ov a}{}_{\un c\un e}\big(F_{\ov d}{}^{\un d\un e}D^{\ov d}F_{\un b}{}^{\ov b\ov c}-G_{\un b}{}^{\ov c\un d\ov b\un e}+2G^{\un d\ov c}{}_{\un b}{}^{\ov b\un e}+\tfrac{1}{2}G^{\un e\ov c\un d\ov b}{}_{\un b}\big)+F_{\un b}{}^{\ov b}{}_{\ov d}\big(\tfrac{3}{2}G^{\ov a\ov c\un d\ov d}{}_{\un c}+2G^{\ov a\ov d}{}_{\un c}{}^{\ov c\un d}-2G^{\un d\ov c\ov d\ov a}{}_{\un c}-G^{\un d\ov a}{}_{\un c}{}^{\ov c\ov d}\big)+F_{\un c}{}^{\ov b}{}_{\ov d}\big(-\tfrac{3}{2}G^{\ov a\ov c\un d\ov d}{}_{\un b}-2G^{\ov a\ov d}{}_{\un b}{}^{\ov c\un d}+2G^{\un d\ov c\ov d\ov a}{}_{\un b}+G^{\un d\ov a}{}_{\un b}{}^{\ov c\ov d}\big)+F^{\ov a\un d}{}_{\un e}\big(-F_{\ov d\un b}{}^{\un e}D^{\ov d}F_{\un c}{}^{\ov b\ov c}+F_{\ov d\un c}{}^{\un e}D^{\ov d}F_{\un b}{}^{\ov b\ov c}\big)+F_{\ov d\un b}{}^{\un d}\big(-2G^{\ov a\ov c\ov b\ov d}{}_{\un c}-2G^{\ov d\ov c\ov b\ov a}{}_{\un c}\big)+F_{\ov d\un c}{}^{\un d}\big(2G^{\ov a\ov c\ov b\ov d}{}_{\un b}+2G^{\ov d\ov c\ov b\ov a}{}_{\un b}\big)-2F_{\un b}{}^{\un d}{}_{\un e}G^{\ov a\ov b}{}_{\un c}{}^{\ov c\un e}+2F_{\un c}{}^{\un d}{}_{\un e}G^{\ov a\ov b}{}_{\un b}{}^{\ov c\un e}+\tfrac{1}{4}D^{\ov a}F_{\un b}{}^{\ov b\ov c}G_{\un c}{}^{\un d}-\tfrac{1}{4}D^{\ov a}F_{\un c}{}^{\ov b\ov c}G_{\un b}{}^{\un d}+D_{\un e}F_{\un b}{}^{\ov b\ov c}G^{\ov a}{}_{\un c}{}^{\un d\un e}-D_{\un e}F_{\un c}{}^{\ov b\ov c}G^{\ov a}{}_{\un b}{}^{\un d\un e}\big]$\allowbreak\ 
$+G_{\un d\un e}\big[D_{\ov a}F_{\ov b\un a}{}^{\un d}\big(-\tfrac{1}{2}F_{\un b}{}^{\ov a}{}_{\ov c}D^{\ov c}F^{\ov b}{}_{\un c}{}^{\un e}-\tfrac{1}{2}F_{\un b}{}^{\ov b}{}_{\ov c}D^{\ov a}F^{\ov c}{}_{\un c}{}^{\un e}+\tfrac{1}{2}F_{\un c}{}^{\ov a}{}_{\ov c}D^{\ov c}F^{\ov b}{}_{\un b}{}^{\un e}+\tfrac{1}{2}F_{\un c}{}^{\ov b}{}_{\ov c}D^{\ov a}F^{\ov c}{}_{\un b}{}^{\un e}+\tfrac{1}{2}F_{\ov c\un b}{}^{\un e}D^{\ov a}F_{\un c}{}^{\ov b\ov c}-\tfrac{1}{2}F_{\ov c\un c}{}^{\un e}D^{\ov a}F_{\un b}{}^{\ov b\ov c}\big)+F_{\ov a\un b}{}^{\un e}\big(D^{\ov a}F_{\un a\ov b\ov c}\{-\tfrac{1}{8}D_{\un c}F^{\un d\ov b\ov c}+\tfrac{1}{4}D^{\un d}F_{\un c}{}^{\ov b\ov c}\}+D^{\ov a}F_{\un c\ov b\ov c}\{\tfrac{1}{8}D_{\un a}F^{\un d\ov b\ov c}-\tfrac{1}{4}D^{\un d}F_{\un a}{}^{\ov b\ov c}\}\big)+F_{\ov a\un c}{}^{\un e}\big(D^{\ov a}F_{\un a\ov b\ov c}\{\tfrac{1}{8}D_{\un b}F^{\un d\ov b\ov c}-\tfrac{1}{4}D^{\un d}F_{\un b}{}^{\ov b\ov c}\}+D^{\ov a}F_{\un b\ov b\ov c}\{-\tfrac{1}{8}D_{\un a}F^{\un d\ov b\ov c}+\tfrac{1}{4}D^{\un d}F_{\un a}{}^{\ov b\ov c}\}\big)+D_{\un c}F^{\un e}{}_{\ov a\ov b}\big(-\tfrac{1}{8}G_{\un a}{}^{\ov b\un d\ov a}{}_{\un b}-\tfrac{1}{8}G_{\un b}{}^{\ov a\un d\ov b}{}_{\un a}+\tfrac{1}{4}G^{\un d\ov a}{}_{\un b}{}^{\ov b}{}_{\un a}+\tfrac{1}{4}G^{\un d\ov b}{}_{\un a}{}^{\ov a}{}_{\un b}\big)+D^{\un e}F_{\un c\ov a\ov b}\big(\tfrac{1}{4}G_{\un a}{}^{\ov b\un d\ov a}{}_{\un b}+\tfrac{1}{4}G_{\un b}{}^{\ov a\un d\ov b}{}_{\un a}-\tfrac{1}{2}G^{\un d\ov a}{}_{\un b}{}^{\ov b}{}_{\un a}-\tfrac{1}{2}G^{\un d\ov b}{}_{\un a}{}^{\ov a}{}_{\un b}\big)+F_{\un a\ov a\ov b}\big(\tfrac{1}{2}D^{\ov a}F_{\ov c\un b}{}^{\un d}D^{\ov b}F^{\ov c}{}_{\un c}{}^{\un e}+\tfrac{1}{2}D_{\ov c}F^{\ov a}{}_{\un b}{}^{\un d}D^{\ov c}F^{\ov b}{}_{\un c}{}^{\un e}\big)+D_{\un b}F^{\un e}{}_{\ov a\ov b}\big(\tfrac{1}{8}G_{\un a}{}^{\ov b\un d\ov a}{}_{\un c}%
-\tfrac{1}{4}G^{\un d\ov b}{}_{\un a}{}^{\ov a}{}_{\un c}\big)+D^{\un e}F_{\un b\ov a\ov b}\big(-\tfrac{1}{4}G_{\un a}{}^{\ov b\un d\ov a}{}_{\un c}+\tfrac{1}{2}G^{\un d\ov b}{}_{\un a}{}^{\ov a}{}_{\un c}\big)\big]$\allowbreak\ 
$+G_{\ov a\ov b\un d\ov c\un e}\big[F_{\un a}{}^{\un d\un e}\big(-2G^{\ov a\ov c}{}_{\un b}{}^{\ov b}{}_{\un c}+2G^{\ov a\ov c}{}_{\un c}{}^{\ov b}{}_{\un b}+2\tilde G^{\ov b\ov c}{}_{\un b}{}^{\ov a}{}_{\un c}-2\tilde G^{\ov b\ov c}{}_{\un c}{}^{\ov a}{}_{\un b}\big)+F_{\un b}{}^{\un d\un e}\big(-2G^{\ov a\ov b}{}_{\un a}{}^{\ov c}{}_{\un c}+2G^{\ov a\ov c}{}_{\un a}{}^{\ov b}{}_{\un c}-2\tilde G^{\ov b\ov c}{}_{\un a}{}^{\ov a}{}_{\un c}+2\tilde G^{\ov b\ov c}{}_{\un c}{}^{\ov a}{}_{\un a}\big)+F_{\un c}{}^{\un d\un e}\big(2G^{\ov a\ov b}{}_{\un a}{}^{\ov c}{}_{\un b}-2G^{\ov a\ov c}{}_{\un a}{}^{\ov b}{}_{\un b}+2\tilde G^{\ov b\ov c}{}_{\un a}{}^{\ov a}{}_{\un b}-2\tilde G^{\ov b\ov c}{}_{\un b}{}^{\ov a}{}_{\un a}\big)+D_{\un a}F^{\un d\ov b\ov c}\big(G^{\ov a}{}_{\un b\un c}{}^{\un e}-G^{\ov a}{}_{\un c\un b}{}^{\un e}\big)+D_{\un b}F^{\un d\ov b\ov c}\big(-G^{\ov a}{}_{\un a\un c}{}^{\un e}+G^{\ov a}{}_{\un c\un a}{}^{\un e}\big)+D_{\un c}F^{\un d\ov b\ov c}\big(G^{\ov a}{}_{\un a\un b}{}^{\un e}-G^{\ov a}{}_{\un b\un a}{}^{\un e}\big)+D^{\un d}F_{\un a}{}^{\ov b\ov c}\big(-2G^{\ov a}{}_{\un b\un c}{}^{\un e}+2G^{\ov a}{}_{\un c\un b}{}^{\un e}\big)+D^{\un d}F_{\un b}{}^{\ov b\ov c}\big(2G^{\ov a}{}_{\un a\un c}{}^{\un e}-2G^{\ov a}{}_{\un c\un a}{}^{\un e}\big)+D^{\un d}F_{\un c}{}^{\ov b\ov c}\big(-2G^{\ov a}{}_{\un a\un b}{}^{\un e}+2G^{\ov a}{}_{\un b\un a}{}^{\un e}\big)\big]$\allowbreak\ 
$+G_{\ov a\un d\un e}\big[D^{\ov a}F_{\ov b\un a}{}^{\un e}\big(-\tfrac{1}{2}G^{\ov b}{}_{\un b\un c}{}^{\un d}+\tfrac{1}{2}G^{\ov b}{}_{\un c\un b}{}^{\un d}\big)+D^{\ov a}F_{\ov b\un b}{}^{\un e}\big(\tfrac{1}{2}G^{\ov b}{}_{\un a\un c}{}^{\un d}-\tfrac{1}{2}G^{\ov b}{}_{\un c\un a}{}^{\un d}\big)+D^{\ov a}F_{\ov b\un c}{}^{\un e}\big(-\tfrac{1}{2}G^{\ov b}{}_{\un a\un b}{}^{\un d}+\tfrac{1}{2}G^{\ov b}{}_{\un b\un a}{}^{\un d}\big)+D_{\un a}F^{\un d\ov a}{}_{\ov b}\big(\tfrac{1}{4}G^{\ov b}{}_{\un b\un c}{}^{\un e}-\tfrac{1}{4}G^{\ov b}{}_{\un c\un b}{}^{\un e}\big)+D_{\un b}F^{\un d\ov a}{}_{\ov b}\big(-\tfrac{1}{4}G^{\ov b}{}_{\un a\un c}{}^{\un e}+\tfrac{1}{4}G^{\ov b}{}_{\un c\un a}{}^{\un e}\big)+D_{\un c}F^{\un d\ov a}{}_{\ov b}\big(\tfrac{1}{4}G^{\ov b}{}_{\un a\un b}{}^{\un e}-\tfrac{1}{4}G^{\ov b}{}_{\un b\un a}{}^{\un e}\big)+D^{\un d}F_{\un a}{}^{\ov a}{}_{\ov b}\big(-\tfrac{1}{2}G^{\ov b}{}_{\un b\un c}{}^{\un e}+\tfrac{1}{2}G^{\ov b}{}_{\un c\un b}{}^{\un e}\big)+D^{\un d}F_{\un b}{}^{\ov a}{}_{\ov b}\big(\tfrac{1}{2}G^{\ov b}{}_{\un a\un c}{}^{\un e}-\tfrac{1}{2}G^{\ov b}{}_{\un c\un a}{}^{\un e}\big)+D^{\un d}F_{\un c}{}^{\ov a}{}_{\ov b}\big(-\tfrac{1}{2}G^{\ov b}{}_{\un a\un b}{}^{\un e}+\tfrac{1}{2}G^{\ov b}{}_{\un b\un a}{}^{\un e}\big)+D_{\ov b}F^{\ov a}{}_{\un a}{}^{\un e}\big(-\tfrac{1}{2}G^{\ov b}{}_{\un b\un c}{}^{\un d}+\tfrac{1}{2}G^{\ov b}{}_{\un c\un b}{}^{\un d}\big)+D_{\ov b}F^{\ov a}{}_{\un b}{}^{\un e}\big(\tfrac{1}{2}G^{\ov b}{}_{\un a\un c}{}^{\un d}-\tfrac{1}{2}G^{\ov b}{}_{\un c\un a}{}^{\un d}\big)+D_{\ov b}F^{\ov a}{}_{\un c}{}^{\un e}\big(-\tfrac{1}{2}G^{\ov b}{}_{\un a\un b}{}^{\un d}+\tfrac{1}{2}G^{\ov b}{}_{\un b\un a}{}^{\un d}\big)\big]$\allowbreak\ 
$+G_{\ov a\ov b\ov c\un b}\big[D^{\ov a}F_{\un a\ov d\ov e}\big(-\tfrac{1}{2}G^{\ov b\ov d\ov e\ov c}{}_{\un c}-\tfrac{1}{2}G^{\ov c\ov d\ov e\ov b}{}_{\un c}\big)+D^{\ov b}F_{\un c\ov d\ov e}\big(-\tfrac{1}{2}G^{\ov a\ov d\ov e\ov c}{}_{\un a}-\tfrac{1}{2}G^{\ov c\ov d\ov e\ov a}{}_{\un a}\big)+D_{\ov d}F_{\un a}{}^{\ov c}{}_{\ov e}\big(\tfrac{1}{2}G^{\ov d\ov a\ov b\ov e}{}_{\un c}+\tfrac{1}{2}G^{\ov e\ov a\ov b\ov d}{}_{\un c}\big)+D_{\ov d}F_{\un c}{}^{\ov c}{}_{\ov e}\big(-\tfrac{1}{2}G^{\ov d\ov a\ov b\ov e}{}_{\un a}-\tfrac{1}{2}G^{\ov e\ov a\ov b\ov d}{}_{\un a}\big)+G^{\ov c\ov b}{}_{\un c\ov d\un d}\big(-D_{\un a}F^{\un d\ov a\ov d}+2D^{\un d}F_{\un a}{}^{\ov a\ov d}\big)+\tilde G^{\ov a\ov b}{}_{\un a\ov d\un d}\big(-\tfrac{1}{4}D_{\un c}F^{\un d\ov c\ov d}+\tfrac{1}{2}D^{\un d}F_{\un c}{}^{\ov c\ov d}\big)+\tilde G^{\ov a\ov b}{}_{\un c\ov d\un d}\big(\tfrac{1}{4}D_{\un a}F^{\un d\ov c\ov d}-\tfrac{1}{2}D^{\un d}F_{\un a}{}^{\ov c\ov d}\big)-\tfrac{1}{2}D^{\ov c}F^{\ov a}{}_{\un a\un d}G^{\ov b}{}_{\un c}{}^{\un d}-\tfrac{1}{2}D^{\ov c}F^{\ov b}{}_{\un c\un d}G^{\ov a}{}_{\un a}{}^{\un d}-2D_{\ov d}F_{\un c}{}^{\ov b}{}_{\ov e}G^{\ov c\ov a\ov e\ov d}{}_{\un a}-\tfrac{1}{2}D^{\ov c}D^{\ov a}F_{\un a\ov d\ov e}G^{\ov d\ov e\ov b}{}_{\un c}-D^{\ov c}D_{\ov d}F_{\un a}{}^{\ov a}{}_{\ov e}G^{\ov b\ov e\ov d}{}_{\un c}+D_{\ov d}D^{\ov c}F_{\un a}{}^{\ov b}{}_{\ov e}G^{\ov a\ov e\ov d}{}_{\un c}-\tfrac{1}{2}D_{\ov d}D_{\ov e}F_{\un a}{}^{\ov a\ov b}G^{\ov c\ov e\ov d}{}_{\un c}\big]$\allowbreak\ 
$+F_{\ov a\un d\un e}\big[G_{\ov b\un a}{}^{\un d}\big(\tfrac{1}{2}F_{\ov c\un b}{}^{\un e}D^{\ov c}F_{\un c}{}^{\ov a\ov b}-\tfrac{1}{2}F_{\ov c\un c}{}^{\un e}D^{\ov c}F_{\un b}{}^{\ov a\ov b}+\tfrac{1}{4}G_{\un b}{}^{\ov a\un e\ov b}{}_{\un c}-\tfrac{1}{4}G_{\un c}{}^{\ov a\un e\ov b}{}_{\un b}-\tfrac{1}{2}G^{\un e\ov a}{}_{\un b}{}^{\ov b}{}_{\un c}+\tfrac{1}{2}G^{\un e\ov a}{}_{\un c}{}^{\ov b}{}_{\un b}\big)+G_{\ov b\un b}{}^{\un d}\big(\tfrac{1}{2}F_{\ov c\un c}{}^{\un e}D^{\ov c}F_{\un a}{}^{\ov a\ov b}-\tfrac{1}{4}G_{\un a}{}^{\ov a\un e\ov b}{}_{\un c}+\tfrac{1}{2}G^{\un e\ov a}{}_{\un a}{}^{\ov b}{}_{\un c}\big)+G_{\ov b\un c}{}^{\un d}\big(-\tfrac{1}{2}F_{\ov c\un b}{}^{\un e}D^{\ov c}F_{\un a}{}^{\ov a\ov b}+\tfrac{1}{4}G_{\un a}{}^{\ov a\un e\ov b}{}_{\un b}-\tfrac{1}{2}G^{\un e\ov a}{}_{\un a}{}^{\ov b}{}_{\un b}\big)+G^{\ov a}{}_{\ov b\un a\ov c\un b}\big(-G^{\un e\ov b}{}_{\un c}{}^{\ov c\un d}+G^{\un e\ov c}{}_{\un c}{}^{\ov b\un d}\big)+G^{\ov a}{}_{\ov b\un a\ov c\un c}\big(G^{\un e\ov b}{}_{\un b}{}^{\ov c\un d}-G^{\un e\ov c}{}_{\un b}{}^{\ov b\un d}\big)+G^{\un e}{}_{\ov b\un a\ov c}{}^{\un d}\big(G^{\ov a\ov c}{}_{\un b}{}^{\ov b}{}_{\un c}-G^{\ov a\ov c}{}_{\un c}{}^{\ov b}{}_{\un b}\big)\big]$\allowbreak\ 
$+\tilde G_{\ov a\ov b\un a\ov c\un d}\big[F_{\un b}{}^{\ov a}{}_{\ov d}\big(\tilde G^{\ov d\ov b}{}_{\un c}{}^{\ov c\un d}-\tfrac{1}{2}G_{\un c}{}^{\ov d\ov b\ov c\un d}-\tfrac{1}{2}G_{\un c}{}^{\ov c\un d\ov d\ov b}+G^{\un d\ov c}{}_{\un c}{}^{\ov d\ov b}\big)+F_{\un c}{}^{\ov a}{}_{\ov d}\big(-\tilde G^{\ov d\ov b}{}_{\un b}{}^{\ov c\un d}+\tfrac{1}{2}G_{\un b}{}^{\ov d\ov b\ov c\un d}+\tfrac{1}{2}G_{\un b}{}^{\ov c\un d\ov d\ov b}-G^{\un d\ov c}{}_{\un b}{}^{\ov d\ov b}\big)+G^{\ov a\ov b}{}_{\ov d\un c}\big(-\tfrac{1}{4}D_{\un b}F^{\un d\ov c\ov d}+\tfrac{1}{2}D^{\un d}F_{\un b}{}^{\ov c\ov d}\big)-F_{\un b}{}^{\un d}{}_{\un e}G^{\ov c\ov b\un e\ov a}{}_{\un c}+F_{\un c}{}^{\un d}{}_{\un e}G^{\ov c\ov b\un e\ov a}{}_{\un b}+\tfrac{1}{8}D^{\ov c}F_{\un b}{}^{\ov a\ov b}G_{\un c}{}^{\un d}-\tfrac{1}{8}D^{\ov c}F_{\un c}{}^{\ov a\ov b}G_{\un b}{}^{\un d}\big]$\allowbreak\ 
$+G_{\ov a\ov b\ov c\ov d\un a}\big[F_{\un b}{}^{\ov b}{}_{\ov e}\big(-2G^{\ov a\ov e\ov c\ov d}{}_{\un c}-2G^{\ov d\ov e\ov c\ov a}{}_{\un c}\big)+F_{\un c}{}^{\ov b}{}_{\ov e}\big(2G^{\ov a\ov e\ov c\ov d}{}_{\un b}+2G^{\ov d\ov e\ov c\ov a}{}_{\un b}\big)+D_{\ov e}F_{\un b}{}^{\ov b\ov c}\big(\tfrac{1}{2}G^{\ov a\ov e\ov d}{}_{\un c}+\tfrac{1}{2}G^{\ov d\ov e\ov a}{}_{\un c}\big)+G^{\ov b\ov c}{}_{\ov e\un c}\big(-\tfrac{1}{2}D^{\ov a}F_{\un b}{}^{\ov d\ov e}-\tfrac{1}{2}D^{\ov d}F_{\un b}{}^{\ov a\ov e}\big)-2F^{\ov d}{}_{\un b\un d}G^{\ov a\ov b}{}_{\un c}{}^{\ov c\un d}+2F^{\ov d}{}_{\un c\un d}G^{\ov a\ov b}{}_{\un b}{}^{\ov c\un d}-2D^{\ov d}F_{\un b}{}^{\ov c}{}_{\ov e}G^{\ov b\ov e\ov a}{}_{\un c}\big]$\allowbreak\ 
$+\tilde G_{\ov a\ov b\un b\ov c\un d}\big[F_{\un a}{}^{\ov a}{}_{\ov d}\big(\tilde G^{\ov b\ov d}{}_{\un c}{}^{\ov c\un d}-\tfrac{1}{2}G_{\un c}{}^{\ov b\ov d\ov c\un d}-\tfrac{1}{2}G_{\un c}{}^{\ov c\un d\ov b\ov d}+G^{\un d\ov c}{}_{\un c}{}^{\ov b\ov d}\big)+F_{\un c}{}^{\ov a}{}_{\ov d}\big(-\tfrac{1}{2}G_{\un a}{}^{\ov d\ov b\ov c\un d}-\tfrac{1}{2}G_{\un a}{}^{\ov c\un d\ov d\ov b}+G^{\un d\ov c}{}_{\un a}{}^{\ov d\ov b}\big)+F_{\un a}{}^{\un d}{}_{\un e}\big(G^{\ov c\ov b\un e\ov a}{}_{\un c}+\tfrac{1}{2}\tilde G^{\ov a\ov b}{}_{\un c}{}^{\ov c\un e}\big)-F_{\un c}{}^{\un d}{}_{\un e}G^{\ov c\ov b\un e\ov a}{}_{\un a}+\tfrac{1}{8}D^{\ov c}F_{\un c}{}^{\ov a\ov b}G_{\un a}{}^{\un d}\big]$\allowbreak\ 
$+G_{\ov a\un a\un d}\big[F^{\ov a}{}_{\un b\un e}\big(\tfrac{1}{8}G_{\un c}{}^{\un d\un e}-\tfrac{1}{4}G^{\un d}{}_{\un c}{}^{\un e}\big)+F^{\ov a}{}_{\un c\un e}\big(-\tfrac{1}{8}G_{\un b}{}^{\un d\un e}+\tfrac{1}{4}G^{\un d}{}_{\un b}{}^{\un e}\big)+G_{\ov b\un e\un b}{}^{\un d}\big(\tfrac{1}{4}D_{\un c}F^{\un e\ov a\ov b}-\tfrac{1}{2}D^{\un e}F_{\un c}{}^{\ov a\ov b}\big)+G_{\ov b\un e\un c}{}^{\un d}\big(-\tfrac{1}{4}D_{\un b}F^{\un e\ov a\ov b}+\tfrac{1}{2}D^{\un e}F_{\un b}{}^{\ov a\ov b}\big)-\tfrac{1}{4}F_{\un b}{}^{\un d}{}_{\un e}G^{\ov a}{}_{\un c}{}^{\un e}+\tfrac{1}{4}F_{\un c}{}^{\un d}{}_{\un e}G^{\ov a}{}_{\un b}{}^{\un e}+\tfrac{1}{2}D_{\ov b}F_{\ov c\un b}{}^{\un d}G^{\ov a\ov c\ov b}{}_{\un c}\big]$\allowbreak\ 
$+\tilde G_{\ov a\ov b\un c\ov c\un d}\big[F_{\un a}{}^{\ov a}{}_{\ov d}\big(\tfrac{1}{2}G_{\un b}{}^{\ov b\ov d\ov c\un d}+\tfrac{1}{2}G_{\un b}{}^{\ov c\un d\ov b\ov d}-G^{\un d\ov c}{}_{\un b}{}^{\ov b\ov d}\big)+F_{\un b}{}^{\ov a}{}_{\ov d}\big(\tfrac{1}{2}G_{\un a}{}^{\ov d\ov b\ov c\un d}+\tfrac{1}{2}G_{\un a}{}^{\ov c\un d\ov d\ov b}-G^{\un d\ov c}{}_{\un a}{}^{\ov d\ov b}\big)-F_{\un a}{}^{\un d}{}_{\un e}G^{\ov c\ov b\un e\ov a}{}_{\un b}+F_{\un b}{}^{\un d}{}_{\un e}G^{\ov c\ov b\un e\ov a}{}_{\un a}\big]$\allowbreak\ 
$+G_{\ov a\un b\un d}\big[F^{\ov a}{}_{\un c\un e}\big(\tfrac{1}{8}G_{\un a}{}^{\un d\un e}-\tfrac{1}{4}G^{\un d}{}_{\un a}{}^{\un e}\big)+G_{\ov b\un e\un a}{}^{\un d}\big(-\tfrac{1}{4}D_{\un c}F^{\un e\ov a\ov b}+\tfrac{1}{2}D^{\un e}F_{\un c}{}^{\ov a\ov b}\big)+G_{\ov b\un e\un c}{}^{\un d}\big(\tfrac{1}{4}D_{\un a}F^{\un e\ov a\ov b}-\tfrac{1}{2}D^{\un e}F_{\un a}{}^{\ov a\ov b}\big)+\tfrac{1}{4}F_{\un a}{}^{\un d}{}_{\un e}G^{\ov a}{}_{\un c}{}^{\un e}-\tfrac{1}{2}D_{\ov b}F_{\ov c\un a}{}^{\un d}G^{\ov a\ov c\ov b}{}_{\un c}\big]$\allowbreak\ 
$+G_{\ov a\ov b\ov c\ov d\un b}\big[F_{\un a}{}^{\ov b}{}_{\ov e}\big(-2G^{\ov a\ov c\ov e\ov d}{}_{\un c}-2G^{\ov d\ov c\ov e\ov a}{}_{\un c}\big)+D_{\ov e}F_{\un a}{}^{\ov b\ov c}\big(-\tfrac{1}{2}G^{\ov a\ov e\ov d}{}_{\un c}-\tfrac{1}{2}G^{\ov d\ov e\ov a}{}_{\un c}\big)+G^{\ov b\ov c}{}_{\ov e\un c}\big(\tfrac{1}{2}D^{\ov a}F_{\un a}{}^{\ov d\ov e}+\tfrac{1}{2}D^{\ov d}F_{\un a}{}^{\ov a\ov e}\big)-F^{\ov d}{}_{\un a\un d}\tilde G^{\ov b\ov c\un d\ov a}{}_{\un c}\big]$\allowbreak\ 
$+D_{\ov a}F_{\un c\ov b\ov c}\big[G_{\un a\un d}\big(\tfrac{1}{4}G^{\ov a\ov b}{}_{\un b}{}^{\ov c\un d}+\tfrac{1}{4}G^{\ov a\ov c\un d\ov b}{}_{\un b}-\tfrac{1}{8}\tilde G^{\ov b\ov c\un d\ov a}{}_{\un b}\big)+G_{\un b\un d}\big(\tfrac{1}{4}G^{\ov a\ov b\un d\ov c}{}_{\un a}+\tfrac{1}{8}\tilde G^{\ov b\ov c\un d\ov a}{}_{\un a}\big)+G^{\ov a}{}_{\un a\un d\un e}G^{\un e\ov b}{}_{\un b}{}^{\ov c\un d}\big]$\allowbreak\ 
$+G_{\ov a\ov b\ov c\ov d\un d}\big[D_{\un b}F^{\un d\ov b\ov c}\big(\tfrac{1}{4}G^{\ov a}{}_{\un a}{}^{\ov d}{}_{\un c}-\tfrac{1}{4}G^{\ov a}{}_{\un c}{}^{\ov d}{}_{\un a}\big)+D_{\un c}F^{\un d\ov b\ov c}\big(-\tfrac{1}{4}G^{\ov a}{}_{\un a}{}^{\ov d}{}_{\un b}+\tfrac{1}{4}G^{\ov a}{}_{\un b}{}^{\ov d}{}_{\un a}\big)-\tfrac{1}{4}D_{\un a}F^{\un d\ov b\ov c}G^{\ov a}{}_{\un b}{}^{\ov d}{}_{\un c}\big]$\allowbreak\ 
$+G_{\ov a\un c\un d}\big[F^{\ov a}{}_{\un b\un e}\big(-\tfrac{1}{8}G_{\un a}{}^{\un d\un e}+\tfrac{1}{4}G^{\un d}{}_{\un a}{}^{\un e}\big)+G_{\ov b\un e\un a}{}^{\un d}\big(\tfrac{1}{4}D_{\un b}F^{\un e\ov a\ov b}-\tfrac{1}{2}D^{\un e}F_{\un b}{}^{\ov a\ov b}\big)\big]$\allowbreak\ 
$+D_{\ov a}F_{\un b\ov b\ov c}\big[G_{\un a\un d}\big(-\tfrac{1}{4}G^{\ov a\ov c\un d\ov b}{}_{\un c}+\tfrac{1}{8}\tilde G^{\ov b\ov c\un d\ov a}{}_{\un c}\big)-G^{\ov a}{}_{\un a\un d\un e}G^{\un e\ov b}{}_{\un c}{}^{\ov c\un d}\big]$\allowbreak\ 
$+G_{\ov a\ov b\un b\ov c\un d}\big[2F_{\un a}{}^{\un d}{}_{\un e}G^{\ov a\ov b}{}_{\un c}{}^{\ov c\un e}-2F_{\un c}{}^{\un d}{}_{\un e}G^{\ov a\ov c\un e\ov b}{}_{\un a}-D_{\un e}F_{\un a}{}^{\ov b\ov c}G^{\ov a}{}_{\un c}{}^{\un d\un e}\big]$\allowbreak\ 
$+G_{\ov a\ov b\ov c\ov d\un c}\big[F^{\ov d}{}_{\un a\un d}\tilde G^{\ov b\ov c\un d\ov a}{}_{\un b}-F^{\ov d}{}_{\un b\un d}\tilde G^{\ov b\ov c\un d\ov a}{}_{\un a}\big]$\allowbreak\ 
$+G_{\ov a\ov b\un c\ov c\un d}\big[2F_{\un b}{}^{\un d}{}_{\un e}G^{\ov a\ov c\un e\ov b}{}_{\un a}+D_{\un e}F_{\un a}{}^{\ov b\ov c}G^{\ov a}{}_{\un b}{}^{\un d\un e}\big]$
\end{flushleft}

\medskip\noindent\textit{Terms with 6 fluxes and 1 derivative (1116 terms).}\nopagebreak
\begin{flushleft}\scriptsize
$F_{\un d\ov a\ov b}\big[F_{\ov c\un b\un e}\big(G^{\ov b\un e}{}_{\ov d\un c}\{-\tfrac{1}{2}F^{\ov c}{}_{\un a\un f}D^{\un f}F^{\un d\ov a\ov d}-\tfrac{3}{2}G^{\ov c\ov a\un d\ov d}{}_{\un a}+2G^{\ov c\ov d\un d\ov a}{}_{\un a}-2G^{\un d\ov d\ov a\ov c}{}_{\un a}+G_{\un a}{}^{\ov c\un d\ov d\ov a}-G^{\un d\ov c}{}_{\un a}{}^{\ov d\ov a}\}+G^{\ov a\un e}{}_{\ov d\un a}\{-\tfrac{1}{2}F^{\ov c}{}_{\un c\un f}D^{\un f}F^{\un d\ov b\ov d}-\tfrac{3}{2}G^{\ov c\ov b\un d\ov d}{}_{\un c}-2G^{\ov c\ov d}{}_{\un c}{}^{\ov b\un d}+2G^{\un d\ov b\ov d\ov c}{}_{\un c}+G^{\un d\ov c}{}_{\un c}{}^{\ov b\ov d}\}+G^{\ov a}{}_{\un c\ov d}{}^{\un e}\{-\tfrac{1}{2}F^{\ov c}{}_{\un a\un f}D^{\un f}F^{\un d\ov b\ov d}-2G^{\ov c\ov b\un d\ov d}{}_{\un a}+2G^{\un d\ov b\ov d\ov c}{}_{\un a}+G^{\un d\ov c}{}_{\un a}{}^{\ov b\ov d}\}+G^{\ov b}{}_{\un a\ov d}{}^{\un e}\{2G^{\ov c\ov a}{}_{\un c}{}^{\ov d\un d}+2G^{\ov c\ov d\un d\ov a}{}_{\un c}+G_{\un c}{}^{\ov c\un d\ov d\ov a}-G^{\un d\ov c}{}_{\un c}{}^{\ov d\ov a}\}+G^{\ov a}{}_{\ov d}{}^{\ov c}{}_{\un a}\{-G_{\un c}{}^{\ov b\un d\ov d\un e}+2G^{\un d\ov b}{}_{\un c}{}^{\ov d\un e}+\tfrac{1}{2}G^{\un e\ov b\un d\ov d}{}_{\un c}\}+G^{\ov a\ov b\ov c}{}_{\un a}\{-\tfrac{1}{8}G_{\un c}{}^{\un d\un e}+\tfrac{1}{4}G^{\un d}{}_{\un c}{}^{\un e}\}+G_{\ov d\un a}{}^{\un d\un e}\{-\tfrac{1}{2}G^{\ov c\ov a\ov b\ov d}{}_{\un c}-\tfrac{1}{2}G^{\ov d\ov a\ov b\ov c}{}_{\un c}\}+\tfrac{1}{2}F^{\ov c}{}_{\un c\un f}D^{\un e}F^{\un d\ov b}{}_{\ov d}G^{\ov a\un f\ov d}{}_{\un a}+F_{\ov d}{}^{\un e}{}_{\un f}D^{\ov c}F^{\ov d}{}_{\un c}{}^{\un d}G^{\ov a\un f\ov b}{}_{\un a}+\tfrac{1}{2}G_{\ov d}{}^{\ov a\ov b\ov c}{}_{\un a}G^{\ov d}{}_{\un c}{}^{\un d\un e}-2G^{\ov c\ov b}{}_{\un a\ov d\un c}G^{\ov a\un e\ov d\un d}-2G^{\ov c\ov b}{}_{\un a\ov d}{}^{\un d}G^{\ov a\un e\ov d}{}_{\un c}%
+2G^{\ov c}{}_{\ov d\un a}{}^{\ov a}{}_{\un c}G^{\ov b\un d\ov d\un e}-2G^{\ov c}{}_{\ov d}{}^{\un d\ov a}{}_{\un c}G^{\ov b\un e\ov d}{}_{\un a}-G_{\ov d}{}^{\ov a\un d\ov b\un e}G^{\ov c}{}_{\un c}{}^{\ov d}{}_{\un a}-\tfrac{1}{2}G^{\ov a\un e\ov b}{}_{\un a}G^{\ov c}{}_{\un c}{}^{\un d}\big)+F_{\ov c\un c\un e}\big(G^{\ov b\un e}{}_{\ov d\un b}\{\tfrac{1}{2}F^{\ov c}{}_{\un a\un f}D^{\un f}F^{\un d\ov a\ov d}+\tfrac{3}{2}G^{\ov c\ov a\un d\ov d}{}_{\un a}-2G^{\ov c\ov d\un d\ov a}{}_{\un a}+2G^{\un d\ov d\ov a\ov c}{}_{\un a}-G_{\un a}{}^{\ov c\un d\ov d\ov a}+G^{\un d\ov c}{}_{\un a}{}^{\ov d\ov a}\}+G^{\ov a}{}_{\un b\ov d}{}^{\un e}\{\tfrac{1}{2}F^{\ov c}{}_{\un a\un f}D^{\un f}F^{\un d\ov b\ov d}+2G^{\ov c\ov b\un d\ov d}{}_{\un a}-2G^{\un d\ov b\ov d\ov c}{}_{\un a}-G^{\un d\ov c}{}_{\un a}{}^{\ov b\ov d}\}+G^{\ov a}{}_{\ov d}{}^{\ov c}{}_{\un a}\{G_{\un b}{}^{\ov b\un d\ov d\un e}-2G^{\un d\ov b}{}_{\un b}{}^{\ov d\un e}-\tfrac{1}{2}G^{\un e\ov b\un d\ov d}{}_{\un b}\}+G^{\ov a\un e}{}_{\ov d\un a}\{\tfrac{3}{2}G^{\ov c\ov b\un d\ov d}{}_{\un b}-2G^{\un d\ov b\ov d\ov c}{}_{\un b}-G^{\un d\ov c}{}_{\un b}{}^{\ov b\ov d}\}+G^{\ov b}{}_{\un a\ov d}{}^{\un e}\{-2G^{\ov c\ov d\un d\ov a}{}_{\un b}-G_{\un b}{}^{\ov c\un d\ov d\ov a}+G^{\un d\ov c}{}_{\un b}{}^{\ov d\ov a}\}+G^{\ov a\ov b\ov c}{}_{\un a}\{\tfrac{1}{8}G_{\un b}{}^{\un d\un e}-\tfrac{1}{4}G^{\un d}{}_{\un b}{}^{\un e}\}+G_{\ov d}{}^{\ov a\un d\ov b\un e}\{-G^{\ov c}{}_{\un a}{}^{\ov d}{}_{\un b}+G^{\ov c}{}_{\un b}{}^{\ov d}{}_{\un a}\}+G^{\ov b\un e}{}_{\ov d\un a}\{-2G^{\ov c\ov d}{}_{\un b}{}^{\ov a\un d}+2G^{\ov c\ov d\un d\ov a}{}_{\un b}\}-\tfrac{1}{2}G_{\ov d}{}^{\ov a\ov b\ov c}{}_{\un a}G^{\ov d}{}_{\un b}{}^{\un d\un e}+\tfrac{1}{2}G_{\ov d}{}^{\ov a\ov b\ov c}{}_{\un b}G^{\ov d}{}_{\un a}{}^{\un d\un e}%
+2G^{\ov c\ov b}{}_{\un a\ov d\un b}G^{\ov a\un e\ov d\un d}+2G^{\ov c\ov b}{}_{\un a\ov d}{}^{\un d}G^{\ov a\un e\ov d}{}_{\un b}-2G^{\ov c}{}_{\ov d\un a}{}^{\ov a}{}_{\un b}G^{\ov b\un d\ov d\un e}+2G^{\ov c}{}_{\ov d\un b}{}^{\ov a\un e}G^{\ov b}{}_{\un a}{}^{\ov d\un d}+G^{\ov c}{}_{\ov d}{}^{\un d\ov a\un e}G^{\ov b}{}_{\un a}{}^{\ov d}{}_{\un b}-\tfrac{1}{2}G^{\ov a}{}_{\un b}{}^{\ov c}{}_{\un a}G^{\ov b\un d\un e}\big)+F_{\un e\ov c\ov d}\big(G^{\ov a}{}_{\un b}{}^{\ov d}{}_{\un a}\{2G^{\un d\ov b\ov c}{}_{\un c}{}^{\un e}+\tfrac{3}{4}G_{\un c}{}^{\ov b\un d\ov c\un e}-2G^{\un d\ov b}{}_{\un c}{}^{\ov c\un e}+2G^{\un d\ov b\un e\ov c}{}_{\un c}\}+G^{\ov a}{}_{\un c}{}^{\ov d}{}_{\un a}\{-2G^{\un d\ov b\ov c}{}_{\un b}{}^{\un e}-\tfrac{3}{4}G_{\un b}{}^{\ov b\un d\ov c\un e}+2G^{\un d\ov b}{}_{\un b}{}^{\ov c\un e}-2G^{\un d\ov b\un e\ov c}{}_{\un b}\}+G^{\ov a\un e\ov d}{}_{\un a}\{-G_{\un b}{}^{\ov b\un d\ov c}{}_{\un c}+G_{\un c}{}^{\ov b\un d\ov c}{}_{\un b}+2G^{\un d\ov b}{}_{\un b}{}^{\ov c}{}_{\un c}-2G^{\un d\ov b}{}_{\un c}{}^{\ov c}{}_{\un b}\}+G^{\ov a}{}_{\un b\un a}{}^{\un e}\{-\tfrac{1}{2}\tilde G^{\ov c\ov d}{}_{\un c}{}^{\ov b\un d}+\tfrac{1}{4}G_{\un c}{}^{\ov c\ov d\ov b\un d}+\tfrac{1}{4}G_{\un c}{}^{\ov b\un d\ov c\ov d}-\tfrac{1}{2}G^{\un d\ov b}{}_{\un c}{}^{\ov c\ov d}\}+G^{\ov a}{}_{\un c\un a}{}^{\un e}\{\tfrac{1}{2}\tilde G^{\ov c\ov d}{}_{\un b}{}^{\ov b\un d}-\tfrac{1}{4}G_{\un b}{}^{\ov c\ov d\ov b\un d}-\tfrac{1}{4}G_{\un b}{}^{\ov b\un d\ov c\ov d}+\tfrac{1}{2}G^{\un d\ov b}{}_{\un b}{}^{\ov c\ov d}\}+G^{\ov a}{}_{\un b\un c}{}^{\un e}\{-\tfrac{1}{4}G_{\un a}{}^{\ov c\ov d\ov b\un d}-\tfrac{1}{4}G_{\un a}{}^{\ov b\un d\ov c\ov d}+\tfrac{1}{2}G^{\un d\ov b}{}_{\un a}{}^{\ov c\ov d}\}+G^{\ov a}{}_{\un c\un b}{}^{\un e}\{\tfrac{1}{4}G_{\un a}{}^{\ov c\ov d\ov b\un d}%
+\tfrac{1}{4}G_{\un a}{}^{\ov b\un d\ov c\ov d}-\tfrac{1}{2}G^{\un d\ov b}{}_{\un a}{}^{\ov c\ov d}\}+G^{\ov a}{}_{\un b}{}^{\ov d}{}_{\un c}\{-2G^{\un d\ov b\ov c}{}_{\un a}{}^{\un e}-2G^{\un e\ov b\ov c}{}_{\un a}{}^{\un d}\}\big)+G^{\ov a}{}_{\un e\ov c\un a}\big(F_{\un b}{}^{\ov c}{}_{\ov d}\{-G^{\un d\ov b\ov d}{}_{\un c}{}^{\un e}-\tfrac{1}{2}G_{\un c}{}^{\ov b\un d\ov d\un e}+\tfrac{1}{2}G_{\un c}{}^{\ov d\un e\ov b\un d}+G^{\un d\ov b}{}_{\un c}{}^{\ov d\un e}-G^{\un d\ov b\un e\ov d}{}_{\un c}-G^{\un e\ov d}{}_{\un c}{}^{\ov b\un d}\}+F_{\un c}{}^{\ov c}{}_{\ov d}\{G^{\un d\ov b\ov d}{}_{\un b}{}^{\un e}+\tfrac{1}{2}G_{\un b}{}^{\ov b\un d\ov d\un e}-\tfrac{1}{2}G_{\un b}{}^{\ov d\un e\ov b\un d}-G^{\un d\ov b}{}_{\un b}{}^{\ov d\un e}+G^{\un d\ov b\un e\ov d}{}_{\un b}+G^{\un e\ov d}{}_{\un b}{}^{\ov b\un d}\}+G_{\un b}{}^{\un e}\{\tfrac{1}{8}D_{\un c}F^{\un d\ov b\ov c}-\tfrac{1}{4}D^{\un d}F_{\un c}{}^{\ov b\ov c}\}+G_{\un c}{}^{\un e}\{-\tfrac{1}{8}D_{\un b}F^{\un d\ov b\ov c}+\tfrac{1}{4}D^{\un d}F_{\un b}{}^{\ov b\ov c}\}-\tfrac{1}{2}F_{\un b}{}^{\un e}{}_{\un f}G^{\un f\ov b\un d\ov c}{}_{\un c}+\tfrac{1}{2}F_{\un c}{}^{\un e}{}_{\un f}G^{\un f\ov b\un d\ov c}{}_{\un b}\big)+G_{\ov c\un b\ov d\un e}\big(D_{\un a}F^{\un d\ov a\ov c}\{-G^{\ov b}{}_{\un c}{}^{\ov d\un e}+G^{\ov b\un e\ov d}{}_{\un c}\}+D_{\un a}F^{\un d\ov a\ov d}\{G^{\ov b}{}_{\un c}{}^{\ov c\un e}+\tfrac{1}{2}G^{\ov b\un e\ov c}{}_{\un c}\}+D^{\un d}F_{\un a}{}^{\ov a\ov c}\{2G^{\ov b}{}_{\un c}{}^{\ov d\un e}-2G^{\ov b\un e\ov d}{}_{\un c}\}+D^{\un d}F_{\un a}{}^{\ov a\ov d}\{-2G^{\ov b}{}_{\un c}{}^{\ov c\un e}-G^{\ov b\un e\ov c}{}_{\un c}\}+G^{\ov a}{}_{\un c}{}^{\ov c}{}_{\un a}\{2D^{\un d}F^{\un e\ov b\ov d}-2D^{\un e}F^{\un d\ov b\ov d}\}+G^{\ov a\un e\ov b}{}_{\un a}\{-\tfrac{1}{2}D_{\un c}F^{\un d\ov c\ov d}%
+D^{\un d}F_{\un c}{}^{\ov c\ov d}\}+G^{\ov b}{}_{\un a}{}^{\ov c}{}_{\un c}\{2D^{\un d}F^{\un e\ov a\ov d}-2D^{\un e}F^{\un d\ov a\ov d}\}+G^{\ov b}{}_{\un a}{}^{\ov d\un e}\{D_{\un c}F^{\un d\ov a\ov c}-2D^{\un d}F_{\un c}{}^{\ov a\ov c}\}-D^{\ov b}F^{\un d\ov c\ov d}G^{\ov a}{}_{\un c\un a}{}^{\un e}\big)+G^{\ov a}{}_{\un b\ov c\un e}\big(F_{\un a}{}^{\un d}{}_{\un f}\{-G_{\un c}{}^{\ov c\un e\ov b\un f}+2G^{\un e\ov c}{}_{\un c}{}^{\ov b\un f}\}+F_{\un c}{}^{\un e}{}_{\un f}\{-G_{\un a}{}^{\ov b\un d\ov c\un f}+2G^{\un d\ov b}{}_{\un a}{}^{\ov c\un f}\}+D_{\un a}F^{\un d\ov b}{}_{\ov d}\{G^{\ov c}{}_{\un c}{}^{\ov d\un e}-G^{\ov c\un e\ov d}{}_{\un c}\}+D^{\un d}F_{\un a}{}^{\ov b}{}_{\ov d}\{-2G^{\ov c}{}_{\un c}{}^{\ov d\un e}+2G^{\ov c\un e\ov d}{}_{\un c}\}+G^{\ov c}{}_{\un c\ov d\un a}\{-D^{\un d}F^{\un e\ov b\ov d}+D^{\un e}F^{\un d\ov b\ov d}\}+G^{\ov c\un e}{}_{\ov d\un a}\{D_{\un c}F^{\un d\ov b\ov d}-2D^{\un d}F_{\un c}{}^{\ov b\ov d}\}+G_{\un a}{}^{\un e}\{\tfrac{1}{8}D_{\un c}F^{\un d\ov b\ov c}-\tfrac{1}{4}D^{\un d}F_{\un c}{}^{\ov b\ov c}\}+G_{\un c}{}^{\un e}\{-\tfrac{1}{8}D_{\un a}F^{\un d\ov b\ov c}+\tfrac{1}{4}D^{\un d}F_{\un a}{}^{\ov b\ov c}\}\big)+G_{\ov c\un a\ov d\un e}\big(F^{\un d\ov b\ov c}\{G_{\un b}{}^{\ov d\un e\ov a}{}_{\un c}-2G^{\un e\ov d}{}_{\un b}{}^{\ov a}{}_{\un c}\}+F^{\un d\ov c\ov d}\{-\tfrac{1}{2}G_{\un b}{}^{\ov b\un e\ov a}{}_{\un c}+G^{\un e\ov b}{}_{\un b}{}^{\ov a}{}_{\un c}\}+D_{\un b}F^{\un d\ov b\ov c}\{-G^{\ov a}{}_{\un c}{}^{\ov d\un e}+G^{\ov a\un e\ov d}{}_{\un c}\}+D^{\un d}F_{\un b}{}^{\ov b\ov c}\{2G^{\ov a}{}_{\un c}{}^{\ov d\un e}-2G^{\ov a\un e\ov d}{}_{\un c}\}+D^{\un d}F^{\un e\ov b\ov c}\{-2G^{\ov a}{}_{\un b}{}^{\ov d}{}_{\un c}+2G^{\ov a}{}_{\un c}{}^{\ov d}{}_{\un b}\}+G^{\ov a}{}_{\un b}{}^{\ov b\un e}\{-\tfrac{1}{2}D_{\un c}F^{\un d\ov c\ov d}%
+D^{\un d}F_{\un c}{}^{\ov c\ov d}\}+G^{\ov a\un e\ov d}{}_{\un b}\{-D_{\un c}F^{\un d\ov b\ov c}+2D^{\un d}F_{\un c}{}^{\ov b\ov c}\}\big)+F_{\un c}{}^{\un d}{}_{\un e}\big(G^{\ov b}{}_{\ov c\ov d\un a}\{2G^{\ov d\ov a\un e\ov c}{}_{\un b}+2G^{\ov d\ov c}{}_{\un b}{}^{\ov a\un e}\}+G^{\ov a}{}_{\un b}{}^{\ov b}{}_{\un f}\{\tfrac{1}{4}G_{\un a}{}^{\un f\un e}-\tfrac{1}{2}G^{\un f}{}_{\un a}{}^{\un e}\}+G^{\ov a}{}_{\un f}{}^{\ov b}{}_{\un a}\{\tfrac{1}{4}G_{\un b}{}^{\un f\un e}-\tfrac{1}{2}G^{\un f}{}_{\un b}{}^{\un e}\}+G^{\ov b}{}_{\un a\ov c\un f}\{G_{\un b}{}^{\ov c\un f\ov a\un e}-2G^{\un f\ov c}{}_{\un b}{}^{\ov a\un e}\}+G^{\un e}{}_{\un f}\{-\tfrac{1}{4}G_{\un a}{}^{\ov b\un f\ov a}{}_{\un b}+\tfrac{1}{2}G^{\un f\ov b}{}_{\un a}{}^{\ov a}{}_{\un b}\}-\tfrac{1}{4}G^{\ov a\ov b}{}_{\ov c\un a}G^{\ov c}{}_{\un b}{}^{\un e}+\tfrac{1}{2}G^{\ov a\un e}{}_{\un f}G^{\ov b}{}_{\un a\un b}{}^{\un f}\big)+F_{\un a\un e\un f}\big(\tilde G^{\ov a\ov b\un f}{}_{\ov c}{}^{\un e}\{-\tfrac{1}{2}G^{\ov c}{}_{\un b\un c}{}^{\un d}+\tfrac{1}{2}G^{\ov c}{}_{\un c\un b}{}^{\un d}\}+G^{\ov a}{}_{\un b}{}^{\ov b\un e}\{\tfrac{1}{4}G_{\un c}{}^{\un d\un f}-\tfrac{1}{2}G^{\un d}{}_{\un c}{}^{\un f}\}+G^{\ov a}{}_{\un c}{}^{\ov b\un e}\{-\tfrac{1}{4}G_{\un b}{}^{\un d\un f}+\tfrac{1}{2}G^{\un d}{}_{\un b}{}^{\un f}\}-G_{\ov c}{}^{\ov b}{}_{\un b}{}^{\ov a\un f}G^{\ov c}{}_{\un c}{}^{\un d\un e}+G_{\ov c}{}^{\ov b}{}_{\un c}{}^{\ov a\un f}G^{\ov c}{}_{\un b}{}^{\un d\un e}-\tfrac{1}{2}G^{\ov a}{}_{\un b\ov c\un c}G^{\un f\ov b\un d\ov c\un e}-\tfrac{1}{2}G^{\ov b}{}_{\un c\ov c\un b}G^{\un f\ov a\un d\ov c\un e}\big)+F_{\un b}{}^{\un d}{}_{\un e}\big(G^{\ov b}{}_{\ov c\ov d\un a}\{-2G^{\ov d\ov a\un e\ov c}{}_{\un c}-2G^{\ov d\ov c}{}_{\un c}{}^{\ov a\un e}\}+G^{\ov a}{}_{\un c}{}^{\ov b}{}_{\un f}\{-\tfrac{1}{4}G_{\un a}{}^{\un f\un e}%
+\tfrac{1}{2}G^{\un f}{}_{\un a}{}^{\un e}\}+G^{\ov b}{}_{\un a\ov c\un f}\{-G_{\un c}{}^{\ov c\un f\ov a\un e}+2G^{\un f\ov c}{}_{\un c}{}^{\ov a\un e}\}+G^{\un e}{}_{\un f}\{\tfrac{1}{4}G_{\un a}{}^{\ov b\un f\ov a}{}_{\un c}-\tfrac{1}{2}G^{\un f\ov b}{}_{\un a}{}^{\ov a}{}_{\un c}\}+\tfrac{1}{4}G^{\ov a\ov b}{}_{\ov c\un a}G^{\ov c}{}_{\un c}{}^{\un e}-\tfrac{1}{2}G^{\ov a\un e}{}_{\un f}G^{\ov b}{}_{\un a\un c}{}^{\un f}\big)+G^{\ov a}{}_{\ov c\ov d\un a}\big(F_{\un b}{}^{\ov c}{}_{\ov e}\{-\tfrac{3}{2}G^{\ov d\ov b\un d\ov e}{}_{\un c}-2G^{\ov d\ov e}{}_{\un c}{}^{\ov b\un d}+2G^{\un d\ov b\ov e\ov d}{}_{\un c}+G^{\un d\ov d}{}_{\un c}{}^{\ov b\ov e}\}+F_{\un c}{}^{\ov c}{}_{\ov e}\{\tfrac{3}{2}G^{\ov d\ov b\un d\ov e}{}_{\un b}+2G^{\ov d\ov e}{}_{\un b}{}^{\ov b\un d}-2G^{\un d\ov b\ov e\ov d}{}_{\un b}-G^{\un d\ov d}{}_{\un b}{}^{\ov b\ov e}\}-2D^{\ov d}F_{\un b}{}^{\ov c}{}_{\ov e}G^{\ov b\un d\ov e}{}_{\un c}+2D^{\ov d}F_{\un c}{}^{\ov c}{}_{\ov e}G^{\ov b\un d\ov e}{}_{\un b}\big)+G^{\ov a}{}_{\un e\ov c\un f}\big(F_{\un a}{}^{\un d\un e}\{G_{\un b}{}^{\ov c\un f\ov b}{}_{\un c}-G_{\un c}{}^{\ov c\un f\ov b}{}_{\un b}-2G^{\un f\ov c}{}_{\un b}{}^{\ov b}{}_{\un c}+2G^{\un f\ov c}{}_{\un c}{}^{\ov b}{}_{\un b}\}+G^{\ov b}{}_{\un a}{}^{\ov c}{}_{\un b}\{D^{\un d}F_{\un c}{}^{\un e\un f}-D^{\un f}F_{\un c}{}^{\un d\un e}\}+G^{\ov b}{}_{\un a}{}^{\ov c}{}_{\un c}\{-D^{\un d}F_{\un b}{}^{\un e\un f}+D^{\un f}F_{\un b}{}^{\un d\un e}\}+G^{\ov b}{}_{\un c}{}^{\ov c}{}_{\un b}\{-D^{\un d}F_{\un a}{}^{\un e\un f}+D^{\un f}F_{\un a}{}^{\un d\un e}\}\big)+F_{\un b\un e\un f}\big(G^{\ov a}{}_{\un c\ov c}{}^{\un e}\{G_{\un a}{}^{\ov b\un d\ov c\un f}-2G^{\un d\ov b}{}_{\un a}{}^{\ov c\un f}\}+G^{\ov a\un e\ov b}{}_{\un a}\{\tfrac{1}{4}G_{\un c}{}^{\un d\un f}-\tfrac{1}{2}G^{\un d}{}_{\un c}{}^{\un f}\}%
+G_{\ov c}{}^{\ov b}{}_{\un a}{}^{\ov a}{}_{\un c}G^{\ov c\un f\un d\un e}+G_{\ov c}{}^{\ov b}{}_{\un a}{}^{\ov a\un f}G^{\ov c}{}_{\un c}{}^{\un d\un e}-\tfrac{1}{2}\tilde G^{\ov a\ov b}{}_{\un c\ov c}{}^{\un e}G^{\ov c\un f}{}_{\un a}{}^{\un d}-\tfrac{1}{2}\tilde G^{\ov a\ov b\un f}{}_{\ov c}{}^{\un e}G^{\ov c}{}_{\un c\un a}{}^{\un d}+\tfrac{1}{2}G^{\ov a}{}_{\un c\ov c\un a}G^{\un e\ov b\un d\ov c\un f}\big)+D^{\un d}F_{\un e}{}^{\ov b}{}_{\ov c}\big(G^{\ov a\ov c}{}_{\ov d\un c}\{2G^{\ov d}{}_{\un a\un b}{}^{\un e}-2G^{\ov d}{}_{\un b\un a}{}^{\un e}\}+G^{\ov c}{}_{\un a\ov d\un b}\{G^{\ov a}{}_{\un c}{}^{\ov d\un e}-G^{\ov a\un e\ov d}{}_{\un c}\}+2G^{\ov a\ov c}{}_{\ov d\un b}G^{\ov d}{}_{\un c\un a}{}^{\un e}-\tfrac{1}{4}G^{\ov a}{}_{\un b}{}^{\ov c}{}_{\un a}G_{\un c}{}^{\un e}+\tfrac{1}{4}G^{\ov a}{}_{\un b}{}^{\ov c}{}_{\un c}G_{\un a}{}^{\un e}+\tfrac{1}{4}G^{\ov a}{}_{\un c}{}^{\ov c}{}_{\un a}G_{\un b}{}^{\un e}+G^{\ov a\un e}{}_{\ov d\un b}G^{\ov c}{}_{\un a}{}^{\ov d}{}_{\un c}\big)+G_{\ov c\un c\ov d\un e}\big(G^{\ov a}{}_{\un b}{}^{\ov b}{}_{\un a}\{-\tfrac{1}{4}D^{\un d}F^{\un e\ov c\ov d}+\tfrac{1}{2}D^{\un e}F^{\un d\ov c\ov d}\}+G^{\ov a\un e\ov c}{}_{\un b}\{\tfrac{1}{2}D_{\un a}F^{\un d\ov b\ov d}-D^{\un d}F_{\un a}{}^{\ov b\ov d}\}+G^{\ov a\un e\ov d}{}_{\un b}\{D_{\un a}F^{\un d\ov b\ov c}-2D^{\un d}F_{\un a}{}^{\ov b\ov c}\}+G^{\ov b}{}_{\un a}{}^{\ov c}{}_{\un b}\{-2D^{\un d}F^{\un e\ov a\ov d}+2D^{\un e}F^{\un d\ov a\ov d}\}+D^{\ov b}F^{\un d\ov c\ov d}G^{\ov a}{}_{\un b\un a}{}^{\un e}\big)+G^{\ov a\ov b}{}_{\ov c\un a}\big(G_{\ov d\un e\un b}{}^{\un d}\{-\tfrac{1}{4}D_{\un c}F^{\un e\ov c\ov d}+\tfrac{1}{2}D^{\un e}F_{\un c}{}^{\ov c\ov d}\}+G_{\ov d\un e\un c}{}^{\un d}\{\tfrac{1}{4}D_{\un b}F^{\un e\ov c\ov d}-\tfrac{1}{2}D^{\un e}F_{\un b}{}^{\ov c\ov d}\}%
+\tfrac{1}{2}D^{\ov c}F_{\un b\ov d\ov e}G^{\ov d}{}_{\un c}{}^{\ov e\un d}-\tfrac{1}{2}D^{\ov c}F_{\un c\ov d\ov e}G^{\ov d}{}_{\un b}{}^{\ov e\un d}-\tfrac{1}{2}D_{\ov d}F_{\ov e\un b}{}^{\un d}G^{\ov c\ov e\ov d}{}_{\un c}+\tfrac{1}{2}D_{\ov d}F_{\ov e\un c}{}^{\un d}G^{\ov c\ov e\ov d}{}_{\un b}\big)+G^{\ov a}{}_{\ov c\ov d\un b}\big(G^{\ov b\ov c}{}_{\ov e\un a}\{D^{\ov d}F^{\ov e}{}_{\un c}{}^{\un d}+D^{\ov e}F^{\ov d}{}_{\un c}{}^{\un d}\}+G^{\ov c}{}_{\ov e}{}^{\ov d}{}_{\un a}\{D_{\un c}F^{\un d\ov b\ov e}-2D^{\un d}F_{\un c}{}^{\ov b\ov e}\}+G^{\ov c}{}_{\ov e}{}^{\ov d}{}_{\un c}\{-D_{\un a}F^{\un d\ov b\ov e}+2D^{\un d}F_{\un a}{}^{\ov b\ov e}\}-2F_{\un a}{}^{\un d}{}_{\un e}G^{\ov d\ov c}{}_{\un c}{}^{\ov b\un e}-\tfrac{1}{2}D_{\un e}F^{\un d\ov b\ov c}G^{\ov d}{}_{\un c\un a}{}^{\un e}\big)+F^{\un d}{}_{\un e\un f}\big(G_{\ov c}{}^{\ov b}{}_{\un a}{}^{\ov a\un f}\{-\tfrac{1}{2}G^{\ov c}{}_{\un b\un c}{}^{\un e}+\tfrac{1}{2}G^{\ov c}{}_{\un c\un b}{}^{\un e}\}+\tfrac{1}{2}G_{\ov c}{}^{\ov b}{}_{\un b}{}^{\ov a\un f}G^{\ov c}{}_{\un a\un c}{}^{\un e}-\tfrac{1}{2}G_{\ov c}{}^{\ov b}{}_{\un c}{}^{\ov a\un f}G^{\ov c}{}_{\un a\un b}{}^{\un e}-G^{\ov b}{}_{\un a\ov c\un b}G^{\un e\ov c}{}_{\un c}{}^{\ov a\un f}+G^{\ov b}{}_{\un a\ov c\un c}G^{\un e\ov c}{}_{\un b}{}^{\ov a\un f}+G^{\ov b}{}_{\un c\ov c\un b}G^{\un e\ov c}{}_{\un a}{}^{\ov a\un f}\big)+F^{\un d}{}_{\ov c\ov d}\big(G^{\ov a}{}_{\un b}{}^{\ov b}{}_{\un e}\{\tfrac{1}{2}G_{\un a}{}^{\ov d\un e\ov c}{}_{\un c}-G^{\un e\ov d}{}_{\un a}{}^{\ov c}{}_{\un c}\}+G^{\ov a}{}_{\un c}{}^{\ov b}{}_{\un e}\{-\tfrac{1}{2}G_{\un a}{}^{\ov d\un e\ov c}{}_{\un b}+G^{\un e\ov d}{}_{\un a}{}^{\ov c}{}_{\un b}\}+\tfrac{1}{2}G^{\ov a\ov b}{}_{\ov e\un b}G^{\ov e\ov d}{}_{\un a}{}^{\ov c}{}_{\un c}-\tfrac{1}{2}G^{\ov a\ov b}{}_{\ov e\un c}G^{\ov e\ov d}{}_{\un a}{}^{\ov c}{}_{\un b}\big)%
+D_{\un e}F^{\un d\ov b}{}_{\ov c}\big(G^{\ov a\ov c}{}_{\ov d\un c}\{-\tfrac{1}{2}G^{\ov d}{}_{\un a\un b}{}^{\un e}+\tfrac{1}{2}G^{\ov d}{}_{\un b\un a}{}^{\un e}\}+\tfrac{1}{8}G^{\ov a}{}_{\un b}{}^{\ov c}{}_{\un a}G_{\un c}{}^{\un e}-\tfrac{1}{8}G^{\ov a}{}_{\un b}{}^{\ov c}{}_{\un c}G_{\un a}{}^{\un e}-\tfrac{1}{8}G^{\ov a}{}_{\un c}{}^{\ov c}{}_{\un a}G_{\un b}{}^{\un e}-G^{\ov a}{}_{\un c\ov d}{}^{\un e}G^{\ov c}{}_{\un a}{}^{\ov d}{}_{\un b}\big)+D_{\ov c}F^{\un d\ov a}{}_{\ov d}\big(G^{\ov b}{}_{\un a}{}^{\ov d}{}_{\un e}\{-\tfrac{3}{2}G^{\ov c}{}_{\un b\un c}{}^{\un e}+\tfrac{3}{2}G^{\ov c}{}_{\un c\un b}{}^{\un e}\}+G^{\ov b}{}_{\un b}{}^{\ov d}{}_{\un e}\{\tfrac{3}{2}G^{\ov c}{}_{\un a\un c}{}^{\un e}-\tfrac{3}{2}G^{\ov c}{}_{\un c\un a}{}^{\un e}\}+G^{\ov b}{}_{\un c}{}^{\ov d}{}_{\un e}\{-\tfrac{3}{2}G^{\ov c}{}_{\un a\un b}{}^{\un e}+\tfrac{3}{2}G^{\ov c}{}_{\un b\un a}{}^{\un e}\}\big)+G^{\ov b}{}_{\ov c\ov d\un a}\big(G^{\ov a\ov c}{}_{\ov e\un c}\{-D^{\ov d}F^{\ov e}{}_{\un b}{}^{\un d}-D^{\ov e}F^{\ov d}{}_{\un b}{}^{\un d}\}-F_{\un b}{}^{\ov c}{}_{\ov e}G_{\un c}{}^{\ov d\un d\ov e\ov a}+F_{\un c}{}^{\ov c}{}_{\ov e}G_{\un b}{}^{\ov d\un d\ov e\ov a}-D^{\ov d}F_{\un b}{}^{\un d}{}_{\un e}G^{\ov a\un e\ov c}{}_{\un c}+D^{\ov d}F_{\un c}{}^{\un d}{}_{\un e}G^{\ov a\un e\ov c}{}_{\un b}\big)+G^{\ov a}{}_{\un e}{}^{\ov b}{}_{\un f}\big(D_{\ov c}F_{\un a}{}^{\un d\un e}\{\tfrac{1}{2}G^{\ov c}{}_{\un b\un c}{}^{\un f}-\tfrac{1}{2}G^{\ov c}{}_{\un c\un b}{}^{\un f}\}+D_{\ov c}F_{\un b}{}^{\un d\un e}\{-\tfrac{1}{2}G^{\ov c}{}_{\un a\un c}{}^{\un f}+\tfrac{1}{2}G^{\ov c}{}_{\un c\un a}{}^{\un f}\}+D_{\ov c}F_{\un c}{}^{\un d\un e}\{\tfrac{1}{2}G^{\ov c}{}_{\un a\un b}{}^{\un f}-\tfrac{1}{2}G^{\ov c}{}_{\un b\un a}{}^{\un f}\}\big)+F_{\un c\un e\un f}\big(-G_{\ov c}{}^{\ov b}{}_{\un a}{}^{\ov a}{}_{\un b}G^{\ov c\un f\un d\un e}%
-G_{\ov c}{}^{\ov b}{}_{\un a}{}^{\ov a\un f}G^{\ov c}{}_{\un b}{}^{\un d\un e}+\tfrac{1}{2}\tilde G^{\ov a\ov b}{}_{\un b\ov c}{}^{\un e}G^{\ov c\un f}{}_{\un a}{}^{\un d}+\tfrac{1}{2}\tilde G^{\ov a\ov b\un f}{}_{\ov c}{}^{\un e}G^{\ov c}{}_{\un b\un a}{}^{\un d}-\tfrac{1}{2}G^{\ov a}{}_{\un b\ov c\un a}G^{\un e\ov b\un d\ov c\un f}\big)+F_{\ov c\un a\un e}\big(G_{\ov d\un b}{}^{\un d\un e}\{\tfrac{1}{2}G^{\ov c\ov a\ov b\ov d}{}_{\un c}+\tfrac{1}{2}G^{\ov d\ov a\ov b\ov c}{}_{\un c}\}+G_{\ov d\un c}{}^{\un d\un e}\{-\tfrac{1}{2}G^{\ov c\ov a\ov b\ov d}{}_{\un b}-\tfrac{1}{2}G^{\ov d\ov a\ov b\ov c}{}_{\un b}\}\big)+D_{\un a}F^{\un d\ov a}{}_{\ov c}\big(G^{\ov b}{}_{\ov d\ov e\un c}G^{\ov c\ov d\ov e}{}_{\un b}+\tfrac{1}{4}G_{\ov d\ov e}{}^{\ov b}{}_{\un c}G^{\ov d\ov e\ov c}{}_{\un b}-\tfrac{1}{8}G^{\ov b}{}_{\un c}{}^{\ov c}{}_{\un e}G_{\un b}{}^{\un e}-\tfrac{1}{8}G^{\ov b}{}_{\un e}{}^{\ov c}{}_{\un b}G_{\un c}{}^{\un e}\big)+D^{\un d}F_{\un a}{}^{\ov a}{}_{\ov c}\big(-2G^{\ov b}{}_{\ov d\ov e\un c}G^{\ov c\ov d\ov e}{}_{\un b}-\tfrac{1}{2}G_{\ov d\ov e}{}^{\ov b}{}_{\un c}G^{\ov d\ov e\ov c}{}_{\un b}+\tfrac{1}{4}G^{\ov b}{}_{\un c}{}^{\ov c}{}_{\un e}G_{\un b}{}^{\un e}+\tfrac{1}{4}G^{\ov b}{}_{\un e}{}^{\ov c}{}_{\un b}G_{\un c}{}^{\un e}\big)+G_{\ov c\ov d\ov e\un a}\big(G^{\ov a\ov c\ov e}{}_{\un c}\{-D_{\un b}F^{\un d\ov b\ov d}+2D^{\un d}F_{\un b}{}^{\ov b\ov d}\}+\tfrac{1}{2}D^{\ov e}F^{\ov d}{}_{\un b}{}^{\un d}G^{\ov a\ov b\ov c}{}_{\un c}-\tfrac{1}{2}D^{\ov e}F^{\ov d}{}_{\un c}{}^{\un d}G^{\ov a\ov b\ov c}{}_{\un b}\big)+G^{\ov a}{}_{\un c\ov c\un e}\big(F_{\un a}{}^{\un d}{}_{\un f}\{G_{\un b}{}^{\ov c\un e\ov b\un f}-2G^{\un e\ov c}{}_{\un b}{}^{\ov b\un f}\}+G_{\un a}{}^{\un e}\{-\tfrac{1}{8}D_{\un b}F^{\un d\ov b\ov c}+\tfrac{1}{4}D^{\un d}F_{\un b}{}^{\ov b\ov c}\}\big)%
+G^{\ov b\un d}{}_{\ov c\un e}\big(G^{\ov a}{}_{\un b\ov d\un a}\{\tfrac{5}{4}D_{\un c}F^{\un e\ov c\ov d}-2D^{\un e}F_{\un c}{}^{\ov c\ov d}\}+G^{\ov a}{}_{\un c\ov d\un a}\{-\tfrac{5}{4}D_{\un b}F^{\un e\ov c\ov d}+2D^{\un e}F_{\un b}{}^{\ov c\ov d}\}\big)+G_{\ov c\un a\ov d}{}^{\un d}\big(G^{\ov a}{}_{\un c}{}^{\ov b}{}_{\un e}\{-\tfrac{1}{2}D_{\un b}F^{\un e\ov c\ov d}+D^{\un e}F_{\un b}{}^{\ov c\ov d}\}-\tfrac{1}{2}D_{\ov e}F_{\un b}{}^{\ov c\ov d}G^{\ov a\ov b\ov e}{}_{\un c}+\tfrac{1}{2}D_{\ov e}F_{\un c}{}^{\ov c\ov d}G^{\ov a\ov b\ov e}{}_{\un b}\big)+G_{\ov c\un a}{}^{\un d}{}_{\un e}\big(F_{\un b}{}^{\ov c}{}_{\ov d}\{\tfrac{1}{4}G_{\un c}{}^{\ov d\un e\ov a\ov b}-\tfrac{1}{2}G^{\un e\ov d}{}_{\un c}{}^{\ov a\ov b}\}+F_{\un c}{}^{\ov c}{}_{\ov d}\{-\tfrac{1}{4}G_{\un b}{}^{\ov d\un e\ov a\ov b}+\tfrac{1}{2}G^{\un e\ov d}{}_{\un b}{}^{\ov a\ov b}\}\big)+G^{\ov a\ov b}{}_{\ov c\un e}\big(D_{\ov d}F^{\ov c}{}_{\un c}{}^{\un d}\{\tfrac{1}{2}G^{\ov d}{}_{\un a\un b}{}^{\un e}-\tfrac{1}{2}G^{\ov d}{}_{\un b\un a}{}^{\un e}\}+\tfrac{1}{2}D_{\ov d}F^{\ov c}{}_{\un b}{}^{\un d}G^{\ov d}{}_{\un c\un a}{}^{\un e}\big)+G_{\ov c\ov d}{}^{\ov a}{}_{\un b}\big(G^{\ov c\ov d}{}_{\ov e\un c}\{\tfrac{1}{4}D_{\un a}F^{\un d\ov b\ov e}-\tfrac{1}{2}D^{\un d}F_{\un a}{}^{\ov b\ov e}\}+\tfrac{1}{2}F_{\un a}{}^{\un d}{}_{\un e}\tilde G^{\ov c\ov d}{}_{\un c}{}^{\ov b\un e}\big)+G^{\ov a}{}_{\un b}{}^{\ov b}{}_{\un a}\big(G_{\ov c}{}^{\un d}{}_{\ov d\un e}\{-\tfrac{1}{4}D_{\un c}F^{\un e\ov c\ov d}+\tfrac{1}{2}D^{\un e}F_{\un c}{}^{\ov c\ov d}\}-\tfrac{1}{4}D_{\ov c}F^{\un d}{}_{\ov d\ov e}G^{\ov d\ov e\ov c}{}_{\un c}\big)+F^{\ov b\un d}{}_{\un e}G_{\ov c\un a}{}^{\un e}\{\tfrac{1}{2}G^{\ov a}{}_{\un b}{}^{\ov c}{}_{\un c}-\tfrac{1}{2}G^{\ov a}{}_{\un c}{}^{\ov c}{}_{\un b}\}+G^{\ov a}{}_{\un e\ov c\un c}G_{\un b}{}^{\un e}\{-\tfrac{1}{8}D_{\un a}F^{\un d\ov b\ov c}%
+\tfrac{1}{4}D^{\un d}F_{\un a}{}^{\ov b\ov c}\}+G^{\ov b}{}_{\un c\ov c\un b}G_{\un a\un e}\{\tfrac{1}{4}D^{\un d}F^{\un e\ov a\ov c}-\tfrac{1}{8}D^{\un e}F^{\un d\ov a\ov c}\}-\tfrac{1}{2}F^{\ov a\un d}{}_{\un e}G^{\ov b}{}_{\un c\ov c\un a}G^{\ov c}{}_{\un b}{}^{\un e}-\tfrac{1}{2}D_{\ov c}F_{\un c\ov d\ov e}G^{\ov d\ov e\ov b\un d}G^{\ov a}{}_{\un b}{}^{\ov c}{}_{\un a}\big]$\allowbreak\ 
$+G_{\ov a\un a\ov b\un d}\big[F_{\ov c}{}^{\un d}{}_{\un e}\big(F_{\un c}{}^{\ov a}{}_{\ov d}\{-G^{\ov c\ov b\un e\ov d}{}_{\un b}+G^{\ov c\ov d\un e\ov b}{}_{\un b}+\tilde G^{\ov b\ov d}{}_{\un b}{}^{\ov c\un e}-\tfrac{1}{2}G_{\un b}{}^{\ov b\ov d\ov c\un e}+G^{\un e\ov b\ov d\ov c}{}_{\un b}-\tfrac{1}{2}G_{\un b}{}^{\ov c\un e\ov b\ov d}+G^{\un e\ov c}{}_{\un b}{}^{\ov b\ov d}\}+F_{\un b}{}^{\ov a}{}_{\ov d}\{G^{\ov c\ov b\un e\ov d}{}_{\un c}-\tilde G^{\ov b\ov d}{}_{\un c}{}^{\ov c\un e}+\tfrac{1}{2}G_{\un c}{}^{\ov b\ov d\ov c\un e}-G^{\un e\ov b\ov d\ov c}{}_{\un c}+\tfrac{1}{2}G_{\un c}{}^{\ov c\un e\ov b\ov d}-G^{\un e\ov c}{}_{\un c}{}^{\ov b\ov d}\}+F_{\ov d\un b}{}^{\un e}\{-G^{\ov c\ov b\ov a\ov d}{}_{\un c}-G^{\ov d\ov b\ov a\ov c}{}_{\un c}\}+F_{\ov d\un c}{}^{\un e}\{-G^{\ov c\ov a\ov b\ov d}{}_{\un b}-G^{\ov d\ov a\ov b\ov c}{}_{\un b}\}+D_{\ov d}F_{\un b}{}^{\ov a\ov b}\{-G^{\ov c}{}_{\un c}{}^{\ov d\un e}+G^{\ov c\un e\ov d}{}_{\un c}\}+G^{\ov a\ov b}{}_{\ov d\un b}\{\tfrac{1}{2}D_{\un c}F^{\un e\ov c\ov d}-D^{\un e}F_{\un c}{}^{\ov c\ov d}\}+G^{\ov a\ov b}{}_{\ov d\un c}\{-\tfrac{1}{2}D_{\un b}F^{\un e\ov c\ov d}+D^{\un e}F_{\un b}{}^{\ov c\ov d}\}-F^{\ov c}{}_{\un b\un f}G^{\un e\ov b}{}_{\un c}{}^{\ov a\un f}+F^{\ov c}{}_{\un c\un f}G^{\un e\ov b}{}_{\un b}{}^{\ov a\un f}+\tfrac{1}{4}F_{\un c}{}^{\ov a\ov b}G^{\ov c}{}_{\un b}{}^{\un e}+F_{\un c}{}^{\ov b}{}_{\ov d}G^{\ov c\ov a\un e\ov d}{}_{\un b}+\tfrac{1}{4}D^{\ov c}F_{\un b}{}^{\ov a\ov b}G_{\un c}{}^{\un e}-\tfrac{1}{4}D^{\ov c}F_{\un c}{}^{\ov a\ov b}G_{\un b}{}^{\un e}+D^{\ov c}F^{\un e\ov a}{}_{\ov d}G^{\ov b}{}_{\un b}{}^{\ov d}{}_{\un c}-D_{\ov d}F_{\un c}{}^{\ov a\ov b}G^{\ov c\un e\ov d}{}_{\un b}\big)+G_{\ov c\un e\un b}{}^{\un d}\big(-F_{\un c}{}^{\un e}{}_{\un f}D^{\ov c}F^{\un f\ov a\ov b}%
+2G^{\ov c\ov a}{}_{\un c}{}^{\ov b\un e}-G^{\ov c\ov b}{}_{\un c}{}^{\ov a\un e}+G^{\ov c\ov b\un e\ov a}{}_{\un c}-\tilde G^{\ov b\ov a}{}_{\un c}{}^{\ov c\un e}+\tilde G^{\ov b\ov a\un e\ov c}{}_{\un c}+\tfrac{1}{2}G_{\un c}{}^{\ov b\ov a\ov c\un e}-G^{\un e\ov b\ov a\ov c}{}_{\un c}+\tfrac{1}{2}G_{\un c}{}^{\ov c\un e\ov b\ov a}-G^{\un e\ov c}{}_{\un c}{}^{\ov b\ov a}\big)+G_{\ov c\un b\ov d\un e}\big(F_{\un c}{}^{\ov a\ov b}\{\tfrac{1}{4}D^{\un d}F^{\un e\ov c\ov d}-\tfrac{1}{2}D^{\un e}F^{\un d\ov c\ov d}\}+F_{\un c}{}^{\ov c\ov d}\{\tfrac{1}{2}D^{\un d}F^{\un e\ov a\ov b}-\tfrac{1}{4}D^{\un e}F^{\un d\ov a\ov b}\}+F^{\ov a}{}_{\un c}{}^{\un e}D^{\ov b}F^{\un d\ov c\ov d}-F^{\ov b}{}_{\un c}{}^{\un e}D^{\ov a}F^{\un d\ov c\ov d}-F^{\ov b\un d\un e}D^{\ov a}F_{\un c}{}^{\ov c\ov d}-F^{\ov c}{}_{\un c}{}^{\un d}D^{\ov d}F^{\un e\ov a\ov b}+F^{\ov d}{}_{\un c}{}^{\un d}D^{\ov c}F^{\un e\ov a\ov b}\big)+F_{\ov c\un b}{}^{\un d}\big(F_{\un c\un e\un f}\{-2G^{\ov c\ov a\un e\ov b\un f}+2G^{\ov c\ov b\un e\ov a\un f}\}+D^{\ov c}F_{\un c\un e\un f}G^{\ov a\un f\ov b\un e}+\tfrac{1}{4}D^{\ov c}F_{\un e}{}^{\ov a\ov b}G_{\un c}{}^{\un e}-\tfrac{3}{2}D^{\ov c}F_{\un e}{}^{\ov b}{}_{\ov d}G^{\ov a}{}_{\un c}{}^{\ov d\un e}-D_{\un e}F_{\un c}{}^{\ov a}{}_{\ov d}G^{\ov b\ov d\ov c\un e}+D_{\ov d}F_{\un e}{}^{\ov a\ov b}G^{\ov c}{}_{\un c}{}^{\ov d\un e}\big)+F_{\ov c\un c\un e}\big(F^{\ov c}{}_{\un b\un f}\{-\tfrac{1}{2}G^{\un e\ov b\un d\ov a\un f}+\tfrac{1}{2}G^{\un f\ov b\un d\ov a\un e}\}+D^{\ov c}F^{\un d\ov b}{}_{\ov d}\{\tfrac{3}{2}G^{\ov a}{}_{\un b}{}^{\ov d\un e}-2G^{\ov a\un e\ov d}{}_{\un b}\}-2D^{\ov c}F_{\un b}{}^{\ov a}{}_{\ov d}G^{\ov b\un d\ov d\un e}-2D^{\ov c}F^{\un d\ov a}{}_{\ov d}G^{\ov b}{}_{\un b}{}^{\ov d\un e}-D^{\ov c}F_{\ov d\un b}{}^{\un d}G^{\ov a\ov b\ov d\un e}\big)%
+G_{\ov c\ov d}{}^{\ov a}{}_{\un c}\big(G^{\ov b\ov d}{}_{\un b}{}^{\ov c\un d}-\tfrac{1}{2}\tilde G^{\ov c\ov d}{}_{\un b}{}^{\ov b\un d}+\tfrac{1}{2}\tilde G^{\ov c\ov d\un d\ov b}{}_{\un b}+\tfrac{1}{4}G_{\un b}{}^{\ov c\ov d\ov b\un d}-\tfrac{1}{2}G^{\un d\ov c\ov d\ov b}{}_{\un b}+\tfrac{1}{4}G_{\un b}{}^{\ov b\un d\ov c\ov d}-\tfrac{1}{2}G^{\un d\ov b}{}_{\un b}{}^{\ov c\ov d}\big)+G_{\ov c\un e\un c}{}^{\un d}\big(F_{\un b}{}^{\un e}{}_{\un f}D^{\ov c}F^{\un f\ov a\ov b}-2G^{\ov c\ov a}{}_{\un b}{}^{\ov b\un e}-\tilde G^{\ov a\ov b}{}_{\un b}{}^{\ov c\un e}-\tfrac{1}{2}G_{\un b}{}^{\ov b\ov a\ov c\un e}+G^{\un e\ov b\ov a\ov c}{}_{\un b}-\tfrac{1}{2}G_{\un b}{}^{\ov c\un e\ov b\ov a}+G^{\un e\ov c}{}_{\un b}{}^{\ov b\ov a}\big)+F_{\ov c\un c}{}^{\un d}\big(F_{\un b\un e\un f}\{2G^{\ov c\ov a\un e\ov b\un f}-2G^{\ov c\ov b\un e\ov a\un f}\}-D^{\ov c}F_{\un b\un e\un f}G^{\ov a\un f\ov b\un e}-\tfrac{1}{4}D^{\ov c}F_{\un e}{}^{\ov a\ov b}G_{\un b}{}^{\un e}+\tfrac{3}{2}D^{\ov c}F_{\un e}{}^{\ov b}{}_{\ov d}G^{\ov a}{}_{\un b}{}^{\ov d\un e}+D_{\un e}F_{\un b}{}^{\ov a}{}_{\ov d}G^{\ov b\ov d\ov c\un e}\big)+G_{\ov c\ov d}{}^{\ov a}{}_{\un b}\big(\tfrac{1}{2}\tilde G^{\ov c\ov d}{}_{\un c}{}^{\ov b\un d}-\tfrac{1}{4}G_{\un c}{}^{\ov c\ov d\ov b\un d}+\tfrac{1}{2}G^{\un d\ov c\ov d\ov b}{}_{\un c}-\tfrac{1}{4}G_{\un c}{}^{\ov b\un d\ov c\ov d}+\tfrac{1}{2}G^{\un d\ov b}{}_{\un c}{}^{\ov c\ov d}\big)+G_{\ov c}{}^{\ov a}{}_{\un b}{}^{\ov b}{}_{\un e}\big(-G^{\ov c}{}_{\un c}{}^{\un d\un e}+G^{\ov c\un d}{}_{\un c}{}^{\un e}-\tilde G^{\ov c}{}_{\un c}{}^{\un d\un e}-\tilde G^{\ov c\un d}{}_{\un c}{}^{\un e}+\tilde G^{\ov c\un e}{}_{\un c}{}^{\un d}\big)+G_{\ov c}{}^{\ov a}{}_{\un c}{}^{\ov b}{}_{\un e}\big(G^{\ov c}{}_{\un b}{}^{\un d\un e}-G^{\ov c\un d}{}_{\un b}{}^{\un e}%
+\tilde G^{\ov c}{}_{\un b}{}^{\un d\un e}+\tilde G^{\ov c\un d}{}_{\un b}{}^{\un e}-\tilde G^{\ov c\un e}{}_{\un b}{}^{\un d}\big)+G^{\ov a}{}_{\un c\ov c\un e}\big(-\tfrac{3}{2}F_{\ov d\un b}{}^{\un e}D^{\ov d}F^{\un d\ov b\ov c}-2G^{\un d\ov b\ov c}{}_{\un b}{}^{\un e}-\tfrac{3}{4}G_{\un b}{}^{\ov b\un d\ov c\un e}+2G^{\un d\ov b}{}_{\un b}{}^{\ov c\un e}-2G^{\un d\ov b\un e\ov c}{}_{\un b}\big)+G^{\ov a}{}_{\un e\ov c\un c}\big(2F_{\ov d\un b}{}^{\un e}D^{\ov d}F^{\un d\ov b\ov c}+G_{\un b}{}^{\ov b\un d\ov c\un e}-2G^{\un d\ov b}{}_{\un b}{}^{\ov c\un e}-G^{\un d\ov b\un e\ov c}{}_{\un b}+G^{\un e\ov b\un d\ov c}{}_{\un b}\big)+G^{\ov b}{}_{\un c\ov c\un e}\big(2F_{\ov d\un b}{}^{\un e}D^{\ov d}F^{\un d\ov a\ov c}-G_{\un b}{}^{\ov c\un e\ov a\un d}-G^{\un d\ov c\un e\ov a}{}_{\un b}+2G^{\un e\ov c}{}_{\un b}{}^{\ov a\un d}+G^{\un e\ov c\un d\ov a}{}_{\un b}\big)+G^{\ov b\un d}{}_{\ov c\un e}\big(2F_{\ov d\un b}{}^{\un e}D^{\ov d}F_{\un c}{}^{\ov a\ov c}-\tfrac{5}{4}G_{\un b}{}^{\ov c\un e\ov a}{}_{\un c}+\tfrac{5}{4}G_{\un c}{}^{\ov c\un e\ov a}{}_{\un b}+2G^{\un e\ov c}{}_{\un b}{}^{\ov a}{}_{\un c}-2G^{\un e\ov c}{}_{\un c}{}^{\ov a}{}_{\un b}\big)+F_{\un b}{}^{\un d}{}_{\un e}\big(G^{\ov b\un e}{}_{\ov c\un f}\{D_{\un c}F^{\un f\ov a\ov c}-2D^{\un f}F_{\un c}{}^{\ov a\ov c}\}+G^{\un e}{}_{\un f}\{\tfrac{1}{4}D_{\un c}F^{\un f\ov a\ov b}-\tfrac{1}{2}D^{\un f}F_{\un c}{}^{\ov a\ov b}\}\big)+F_{\un c}{}^{\un d}{}_{\un e}\big(G^{\ov b\un e}{}_{\ov c\un f}\{-D_{\un b}F^{\un f\ov a\ov c}+2D^{\un f}F_{\un b}{}^{\ov a\ov c}\}+G^{\un e}{}_{\un f}\{-\tfrac{1}{4}D_{\un b}F^{\un f\ov a\ov b}+\tfrac{1}{2}D^{\un f}F_{\un b}{}^{\ov a\ov b}\}\big)+G_{\ov c\ov d}{}^{\ov b}{}_{\un b}\big(-G^{\ov a\ov d}{}_{\un c}{}^{\ov c\un d}-G^{\ov a\ov d\un d\ov c}{}_{\un c}-\tfrac{1}{2}\tilde G^{\ov c\ov d}{}_{\un c}{}^{\ov a\un d}%
-\tfrac{1}{2}\tilde G^{\ov c\ov d\un d\ov a}{}_{\un c}\big)+G^{\ov a}{}_{\un b\ov c\un e}\big(2G^{\un d\ov b\ov c}{}_{\un c}{}^{\un e}+\tfrac{3}{4}G_{\un c}{}^{\ov b\un d\ov c\un e}-2G^{\un d\ov b}{}_{\un c}{}^{\ov c\un e}+2G^{\un d\ov b\un e\ov c}{}_{\un c}\big)+G^{\ov a}{}_{\un e\ov c\un b}\big(-G_{\un c}{}^{\ov b\un d\ov c\un e}+2G^{\un d\ov b}{}_{\un c}{}^{\ov c\un e}+G^{\un d\ov b\un e\ov c}{}_{\un c}-G^{\un e\ov b\un d\ov c}{}_{\un c}\big)+G^{\ov b}{}_{\un b\ov c\un e}\big(G_{\un c}{}^{\ov c\un e\ov a\un d}+G^{\un d\ov c\un e\ov a}{}_{\un c}-2G^{\un e\ov c}{}_{\un c}{}^{\ov a\un d}-G^{\un e\ov c\un d\ov a}{}_{\un c}\big)+G_{\un b\un e}\big(\tfrac{1}{8}G_{\un c}{}^{\ov b\un d\ov a\un e}-\tfrac{1}{4}G^{\un d\ov b}{}_{\un c}{}^{\ov a\un e}+\tfrac{1}{4}G^{\un d\ov b\un e\ov a}{}_{\un c}-\tfrac{1}{8}G^{\un e\ov b\un d\ov a}{}_{\un c}\big)+G_{\un c\un e}\big(-\tfrac{1}{8}G_{\un b}{}^{\ov b\un d\ov a\un e}+\tfrac{1}{4}G^{\un d\ov b}{}_{\un b}{}^{\ov a\un e}-\tfrac{1}{4}G^{\un d\ov b\un e\ov a}{}_{\un b}+\tfrac{1}{8}G^{\un e\ov b\un d\ov a}{}_{\un b}\big)+G^{\un d}{}_{\un e}\big(-\tfrac{5}{16}G_{\un b}{}^{\ov b\un e\ov a}{}_{\un c}+\tfrac{5}{16}G_{\un c}{}^{\ov b\un e\ov a}{}_{\un b}+\tfrac{1}{2}G^{\un e\ov b}{}_{\un b}{}^{\ov a}{}_{\un c}-\tfrac{1}{2}G^{\un e\ov b}{}_{\un c}{}^{\ov a}{}_{\un b}\big)+F_{\un c}{}^{\ov a\ov b}\big(G_{\ov c}{}^{\un d}{}_{\ov d\un e}\{\tfrac{1}{4}D_{\un b}F^{\un e\ov c\ov d}-\tfrac{1}{2}D^{\un e}F_{\un b}{}^{\ov c\ov d}\}+\tfrac{1}{4}D_{\ov c}F^{\un d}{}_{\ov d\ov e}G^{\ov d\ov e\ov c}{}_{\un b}\big)+G^{\ov a}{}_{\ov c\ov d\un c}\big(-2G^{\ov d\ov b}{}_{\un b}{}^{\ov c\un d}+2G^{\ov d\ov c}{}_{\un b}{}^{\ov b\un d}-2G^{\un d\ov b\ov c\ov d}{}_{\un b}\big)+G^{\ov b}{}_{\ov c\ov d\un b}\big(2G^{\ov d\ov a}{}_{\un c}{}^{\ov c\un d}+2G^{\ov d\ov c}{}_{\un c}{}^{\ov a\un d}%
+G^{\ov d\ov c\un d\ov a}{}_{\un c}\big)+G^{\ov a}{}_{\un b\un e}\big(-\tfrac{1}{2}G^{\ov b}{}_{\un c}{}^{\un d\un e}+\tfrac{1}{2}G^{\ov b\un d}{}_{\un c}{}^{\un e}+\tfrac{1}{2}\tilde G^{\ov b\un e}{}_{\un c}{}^{\un d}\big)+G^{\ov a}{}_{\un c\un e}\big(\tfrac{1}{2}G^{\ov b}{}_{\un b}{}^{\un d\un e}-\tfrac{1}{2}G^{\ov b\un d}{}_{\un b}{}^{\un e}-\tfrac{1}{2}\tilde G^{\ov b\un e}{}_{\un b}{}^{\un d}\big)+G_{\ov c\un b}{}^{\un d}{}_{\un e}\big(G^{\ov c\ov b\un e\ov a}{}_{\un c}-\tilde G^{\ov b\ov a}{}_{\un c}{}^{\ov c\un e}-\tilde G^{\ov b\ov a\un e\ov c}{}_{\un c}\big)+F_{\un b\un e\un f}\big(-\tfrac{1}{2}F_{\un c}{}^{\ov a}{}_{\ov c}G^{\un f\ov b\un d\ov c\un e}-D_{\ov c}F_{\un c}{}^{\ov a\ov b}G^{\ov c\un e\un d\un f}\big)+F_{\un c\un e\un f}\big(\tfrac{1}{2}F_{\un b}{}^{\ov a}{}_{\ov c}G^{\un f\ov b\un d\ov c\un e}+D_{\ov c}F_{\un b}{}^{\ov a\ov b}G^{\ov c\un e\un d\un f}\big)+D^{\ov a}F_{\un b\ov c\ov d}\big(-F^{\ov b}{}_{\un c\un e}G^{\ov c\un d\ov d\un e}+F^{\ov b\un d}{}_{\un e}G^{\ov c}{}_{\un c}{}^{\ov d\un e}\big)+G^{\ov a}{}_{\ov c\ov d\un b}\big(-2G^{\ov d\ov c}{}_{\un c}{}^{\ov b\un d}+2G^{\un d\ov b\ov c\ov d}{}_{\un c}\big)+G_{\ov c\ov d}{}^{\ov a\un d}\big(G^{\ov b\ov d}{}_{\un b}{}^{\ov c}{}_{\un c}+\tfrac{1}{2}\tilde G^{\ov c\ov d}{}_{\un c}{}^{\ov b}{}_{\un b}\big)+G_{\ov c\ov d}{}^{\ov b\un d}\big(\tfrac{1}{2}\tilde G^{\ov c\ov d}{}_{\un b}{}^{\ov a}{}_{\un c}-\tfrac{1}{2}\tilde G^{\ov c\ov d}{}_{\un c}{}^{\ov a}{}_{\un b}\big)+G^{\ov b}{}_{\un e\ov c}{}^{\un d}\big(-G^{\un e\ov c}{}_{\un b}{}^{\ov a}{}_{\un c}+G^{\un e\ov c}{}_{\un c}{}^{\ov a}{}_{\un b}\big)+G^{\ov a\un d}{}_{\un e}\big(\tfrac{1}{2}G^{\ov b}{}_{\un b\un c}{}^{\un e}-\tfrac{1}{2}G^{\ov b}{}_{\un c\un b}{}^{\un e}\big)+G^{\ov b}{}_{\un b\un e}\big(-\tfrac{1}{2}G^{\ov a}{}_{\un c}{}^{\un d\un e}%
-\tfrac{1}{2}G^{\ov a\un d}{}_{\un c}{}^{\un e}\big)+G^{\ov b\un d}{}_{\un e}\big(-\tfrac{1}{2}G^{\ov a}{}_{\un b\un c}{}^{\un e}+\tfrac{1}{2}G^{\ov a}{}_{\un c\un b}{}^{\un e}\big)-F^{\ov a}{}_{\un b\un e}D^{\ov b}F^{\un d}{}_{\ov c\ov d}G^{\ov c}{}_{\un c}{}^{\ov d\un e}-G_{\ov c}{}^{\ov a\ov b}{}_{\ov d}{}^{\un d}G^{\ov c}{}_{\un b}{}^{\ov d}{}_{\un c}+\tfrac{1}{2}G^{\ov a\ov b}{}_{\ov c\un c}G^{\ov c}{}_{\un b}{}^{\un d}-2G^{\ov b}{}_{\ov c\ov d\un c}G^{\ov d\ov a}{}_{\un b}{}^{\ov c\un d}+G_{\ov c}{}^{\ov b}{}_{\un b}{}^{\ov a}{}_{\un e}G^{\ov c\un d}{}_{\un c}{}^{\un e}-\tfrac{1}{2}G^{\ov a}{}_{\un b}{}^{\ov b}{}_{\un e}G^{\un d}{}_{\un c}{}^{\un e}+\tfrac{1}{2}G^{\ov a}{}_{\un c}{}^{\ov b}{}_{\un e}G^{\un d}{}_{\un b}{}^{\un e}\big]$\allowbreak\ 
$+G_{\ov a\un d\ov b\un e}\big[G_{\ov c\un b\un a}{}^{\un d}\big(-\tfrac{1}{2}F^{\ov c}{}_{\un c\un f}D^{\un f}F^{\un e\ov a\ov b}-F^{\ov c\un e}{}_{\un f}D^{\un f}F_{\un c}{}^{\ov a\ov b}-2F_{\un c}{}^{\un e}{}_{\un f}D^{\ov c}F^{\un f\ov a\ov b}+2G^{\ov c\ov a}{}_{\un c}{}^{\ov b\un e}-2G^{\ov c\ov a\un e\ov b}{}_{\un c}-2G^{\ov c\ov b}{}_{\un c}{}^{\ov a\un e}+\tfrac{1}{2}G^{\ov c\ov b\un e\ov a}{}_{\un c}-\tilde G^{\ov b\ov a}{}_{\un c}{}^{\ov c\un e}+\tilde G^{\ov b\ov a\un e\ov c}{}_{\un c}-2G^{\un e\ov b\ov a\ov c}{}_{\un c}-\tfrac{1}{2}G_{\un c}{}^{\ov c\un e\ov a\ov b}-G^{\un e\ov c}{}_{\un c}{}^{\ov b\ov a}\big)+G_{\ov c\un c\un a}{}^{\un d}\big(\tfrac{1}{2}F^{\ov c}{}_{\un b\un f}D^{\un f}F^{\un e\ov a\ov b}+F^{\ov c\un e}{}_{\un f}D^{\un f}F_{\un b}{}^{\ov a\ov b}+2F_{\un b}{}^{\un e}{}_{\un f}D^{\ov c}F^{\un f\ov a\ov b}-2G^{\ov c\ov a}{}_{\un b}{}^{\ov b\un e}+2G^{\ov c\ov a\un e\ov b}{}_{\un b}+2G^{\ov c\ov b}{}_{\un b}{}^{\ov a\un e}-\tfrac{1}{2}G^{\ov c\ov b\un e\ov a}{}_{\un b}+\tilde G^{\ov b\ov a}{}_{\un b}{}^{\ov c\un e}-\tilde G^{\ov b\ov a\un e\ov c}{}_{\un b}+2G^{\un e\ov b\ov a\ov c}{}_{\un b}+\tfrac{1}{2}G_{\un b}{}^{\ov c\un e\ov a\ov b}+G^{\un e\ov c}{}_{\un b}{}^{\ov b\ov a}\big)+G^{\ov a}{}_{\un b\ov c\un a}\big(-\tfrac{1}{2}F_{\un c}{}^{\un d}{}_{\un f}D^{\un f}F^{\un e\ov b\ov c}+F^{\un d\un e}{}_{\un f}D^{\un f}F_{\un c}{}^{\ov b\ov c}+F_{\ov d\un c}{}^{\un e}D^{\ov d}F^{\un d\ov b\ov c}+G^{\un e\ov b\ov c}{}_{\un c}{}^{\un d}+\tfrac{1}{2}G_{\un c}{}^{\ov b\un e\ov c\un d}-\tfrac{1}{2}G_{\un c}{}^{\ov c\un d\ov b\un e}-G^{\un d\ov b}{}_{\un c}{}^{\ov c\un e}+G^{\un d\ov c}{}_{\un c}{}^{\ov b\un e}-G^{\un e\ov b}{}_{\un c}{}^{\ov c\un d}+G^{\un e\ov b\un d\ov c}{}_{\un c}-G^{\un e\ov c}{}_{\un c}{}^{\ov b\un d}\big)+G^{\ov a}{}_{\un b\ov c\un c}\big(\tfrac{1}{2}F_{\un a}{}^{\un d}{}_{\un f}D^{\un f}F^{\un e\ov b\ov c}%
-F^{\un d\un e}{}_{\un f}D^{\un f}F_{\un a}{}^{\ov b\ov c}+G_{\un a}{}^{\ov b\ov c\un d\un e}-G^{\un d\ov b\ov c}{}_{\un a}{}^{\un e}-G^{\un e\ov b\ov c}{}_{\un a}{}^{\un d}+\tfrac{1}{2}G_{\un a}{}^{\ov c\un d\ov b\un e}-G_{\un a}{}^{\ov c\un e\ov b\un d}+G^{\un d\ov b}{}_{\un a}{}^{\ov c\un e}-G^{\un d\ov c}{}_{\un a}{}^{\ov b\un e}+G^{\un d\ov c\un e\ov b}{}_{\un a}+G^{\un e\ov c}{}_{\un a}{}^{\ov b\un d}\big)+G^{\ov a}{}_{\un c\ov c\un a}\big(\tfrac{1}{2}F_{\un b}{}^{\un d}{}_{\un f}D^{\un f}F^{\un e\ov b\ov c}-F^{\un d\un e}{}_{\un f}D^{\un f}F_{\un b}{}^{\ov b\ov c}-F_{\ov d\un b}{}^{\un e}D^{\ov d}F^{\un d\ov b\ov c}-G^{\un e\ov b\ov c}{}_{\un b}{}^{\un d}-\tfrac{1}{2}G_{\un b}{}^{\ov b\un e\ov c\un d}+\tfrac{1}{2}G_{\un b}{}^{\ov c\un d\ov b\un e}+G^{\un d\ov b}{}_{\un b}{}^{\ov c\un e}-G^{\un d\ov c}{}_{\un b}{}^{\ov b\un e}+G^{\un e\ov b}{}_{\un b}{}^{\ov c\un d}-G^{\un e\ov b\un d\ov c}{}_{\un b}+G^{\un e\ov c}{}_{\un b}{}^{\ov b\un d}\big)+G^{\ov b}{}_{\un c\ov c\un b}\big(-\tfrac{1}{2}F_{\un a}{}^{\un e}{}_{\un f}D^{\un f}F^{\un d\ov a\ov c}+G_{\un a}{}^{\ov c\ov a\un e\un d}-G^{\un d\ov c\ov a}{}_{\un a}{}^{\un e}-G^{\un e\ov c\ov a}{}_{\un a}{}^{\un d}+G_{\un a}{}^{\ov c\un d\ov a\un e}-\tfrac{1}{2}G_{\un a}{}^{\ov c\un e\ov a\un d}-G^{\un d\ov c}{}_{\un a}{}^{\ov a\un e}-G^{\un e\ov a}{}_{\un a}{}^{\ov c\un d}+G^{\un e\ov c}{}_{\un a}{}^{\ov a\un d}-G^{\un e\ov c\un d\ov a}{}_{\un a}\big)+G_{\ov c\un a\un b}{}^{\un d}\big(\tfrac{1}{2}F^{\ov c}{}_{\un c\un f}D^{\un f}F^{\un e\ov a\ov b}+2F_{\un c}{}^{\un e}{}_{\un f}D^{\ov c}F^{\un f\ov a\ov b}-2G^{\ov c\ov a}{}_{\un c}{}^{\ov b\un e}+2G^{\ov c\ov a\un e\ov b}{}_{\un c}+2G^{\ov c\ov b}{}_{\un c}{}^{\ov a\un e}-\tfrac{1}{2}G^{\ov c\ov b\un e\ov a}{}_{\un c}+2G^{\un e\ov b\ov a\ov c}{}_{\un c}-\tfrac{1}{2}G_{\un c}{}^{\ov c\un e\ov b\ov a}\big)%
+G_{\ov c\un b\un c}{}^{\un d}\big(F^{\ov c\un e}{}_{\un f}D^{\un f}F_{\un a}{}^{\ov a\ov b}+2F_{\un a}{}^{\un e}{}_{\un f}D^{\ov c}F^{\un f\ov a\ov b}+2G^{\ov c\ov a\un e\ov b}{}_{\un a}+2G^{\ov c\ov b}{}_{\un a}{}^{\ov a\un e}-\tfrac{1}{2}G^{\ov c\ov b\un e\ov a}{}_{\un a}+\tfrac{1}{2}G_{\un a}{}^{\ov c\un e\ov a\ov b}+G^{\un e\ov c}{}_{\un a}{}^{\ov b\ov a}\big)+G_{\ov c\un c\un b}{}^{\un d}\big(-F^{\ov c\un e}{}_{\un f}D^{\un f}F_{\un a}{}^{\ov a\ov b}-2F_{\un a}{}^{\un e}{}_{\un f}D^{\ov c}F^{\un f\ov a\ov b}-2G^{\ov c\ov a\un e\ov b}{}_{\un a}-2G^{\ov c\ov b}{}_{\un a}{}^{\ov a\un e}+\tfrac{1}{2}G^{\ov c\ov b\un e\ov a}{}_{\un a}-\tfrac{1}{2}G_{\un a}{}^{\ov c\un e\ov a\ov b}-G^{\un e\ov c}{}_{\un a}{}^{\ov b\ov a}\big)+G_{\un a}{}^{\un d}\big(\tfrac{1}{4}F_{\ov c\un b}{}^{\un e}D^{\ov c}F_{\un c}{}^{\ov a\ov b}-\tfrac{1}{4}F_{\ov c\un c}{}^{\un e}D^{\ov c}F_{\un b}{}^{\ov a\ov b}-\tfrac{1}{8}G_{\un b}{}^{\ov b\un e\ov a}{}_{\un c}+\tfrac{1}{8}G_{\un c}{}^{\ov b\un e\ov a}{}_{\un b}+\tfrac{1}{4}G^{\un e\ov b}{}_{\un b}{}^{\ov a}{}_{\un c}-\tfrac{1}{4}G^{\un e\ov b}{}_{\un c}{}^{\ov a}{}_{\un b}\big)+G_{\ov c}{}^{\ov b}{}_{\un a}{}^{\ov a}{}_{\un b}\big(G^{\ov c}{}_{\un c}{}^{\un d\un e}-G^{\ov c\un d}{}_{\un c}{}^{\un e}+2G^{\ov c\un e}{}_{\un c}{}^{\un d}+\tilde G^{\ov c}{}_{\un c}{}^{\un d\un e}-\tilde G^{\ov c\un e}{}_{\un c}{}^{\un d}\big)+G_{\ov c}{}^{\ov b}{}_{\un a}{}^{\ov a}{}_{\un c}\big(-G^{\ov c}{}_{\un b}{}^{\un d\un e}+G^{\ov c\un d}{}_{\un b}{}^{\un e}-2G^{\ov c\un e}{}_{\un b}{}^{\un d}-\tilde G^{\ov c}{}_{\un b}{}^{\un d\un e}+\tilde G^{\ov c\un e}{}_{\un b}{}^{\un d}\big)+G^{\ov b}{}_{\un a\ov c\un b}\big(-G_{\un c}{}^{\ov c\ov a\un e\un d}+G^{\un e\ov c\ov a}{}_{\un c}{}^{\un d}-G_{\un c}{}^{\ov c\un d\ov a\un e}+G^{\un e\ov a}{}_{\un c}{}^{\ov c\un d}%
+G^{\un e\ov c\un d\ov a}{}_{\un c}\big)+G^{\ov b}{}_{\un a\ov c\un c}\big(G_{\un b}{}^{\ov c\ov a\un e\un d}-G^{\un e\ov c\ov a}{}_{\un b}{}^{\un d}+G_{\un b}{}^{\ov c\un d\ov a\un e}-G^{\un e\ov a}{}_{\un b}{}^{\ov c\un d}-G^{\un e\ov c\un d\ov a}{}_{\un b}\big)+G_{\ov c\un a\un c}{}^{\un d}\big(-2F_{\un b}{}^{\un e}{}_{\un f}D^{\ov c}F^{\un f\ov a\ov b}-2G^{\ov c\ov a\un e\ov b}{}_{\un b}-2G^{\ov c\ov b}{}_{\un b}{}^{\ov a\un e}+\tfrac{1}{2}G^{\ov c\ov b\un e\ov a}{}_{\un b}+\tfrac{1}{2}G_{\un b}{}^{\ov c\un e\ov b\ov a}\big)+G^{\ov a}{}_{\un b}{}^{\ov b}{}_{\un c}\big(\tfrac{3}{16}G_{\un a}{}^{\un d\un e}-\tfrac{3}{16}G_{\un a}{}^{\un e\un d}-\tfrac{1}{2}G^{\un d}{}_{\un a}{}^{\un e}+\tfrac{1}{2}G^{\un e}{}_{\un a}{}^{\un d}\big)+G^{\ov b}{}_{\un b\ov c\un a}\big(G_{\un c}{}^{\ov c\ov a\un e\un d}-G^{\un e\ov c\ov a}{}_{\un c}{}^{\un d}+G_{\un c}{}^{\ov c\un d\ov a\un e}-G^{\un e\ov c\un d\ov a}{}_{\un c}\big)+G^{\ov b}{}_{\un c\ov c\un a}\big(-G_{\un b}{}^{\ov c\ov a\un e\un d}+G^{\un e\ov c\ov a}{}_{\un b}{}^{\un d}-G_{\un b}{}^{\ov c\un d\ov a\un e}+G^{\un e\ov c\un d\ov a}{}_{\un b}\big)+G_{\ov c}{}^{\un e}{}_{\un a}{}^{\un d}\big(-G^{\ov c\ov a}{}_{\un b}{}^{\ov b}{}_{\un c}+G^{\ov c\ov a}{}_{\un c}{}^{\ov b}{}_{\un b}+\tilde G^{\ov b\ov a}{}_{\un b}{}^{\ov c}{}_{\un c}-\tilde G^{\ov b\ov a}{}_{\un c}{}^{\ov c}{}_{\un b}\big)+F_{\un b}{}^{\un d}{}_{\un f}\big(G^{\ov a\un f}{}_{\ov c\un c}\{-D_{\un a}F^{\un e\ov b\ov c}+2D^{\un e}F_{\un a}{}^{\ov b\ov c}\}-D_{\ov c}F_{\un c}{}^{\ov a\ov b}G^{\ov c}{}_{\un a}{}^{\un e\un f}\big)+F_{\un c}{}^{\un d}{}_{\un f}\big(G^{\ov a\un f}{}_{\ov c\un b}\{D_{\un a}F^{\un e\ov b\ov c}-2D^{\un e}F_{\un a}{}^{\ov b\ov c}\}+D_{\ov c}F_{\un b}{}^{\ov a\ov b}G^{\ov c}{}_{\un a}{}^{\un e\un f}\big)+F_{\ov c\un b}{}^{\un e}\big(-2F_{\un c}{}^{\ov b}{}_{\ov d}G^{\ov c\ov d}{}_{\un a}{}^{\ov a\un d}%
-D^{\ov c}F_{\ov d\un a}{}^{\un d}G^{\ov a\ov b\ov d}{}_{\un c}+D_{\un f}F_{\un c}{}^{\ov a\ov b}G^{\ov c}{}_{\un a}{}^{\un d\un f}\big)+F_{\ov c\un c}{}^{\un e}\big(2F_{\un b}{}^{\ov b}{}_{\ov d}G^{\ov c\ov d}{}_{\un a}{}^{\ov a\un d}+D^{\ov c}F_{\ov d\un a}{}^{\un d}G^{\ov a\ov b\ov d}{}_{\un b}-D_{\un f}F_{\un b}{}^{\ov a\ov b}G^{\ov c}{}_{\un a}{}^{\un d\un f}\big)+F_{\ov c\un c\un f}\big(-2F_{\un a}{}^{\un d\un e}G^{\ov c\ov a}{}_{\un b}{}^{\ov b\un f}-2F_{\un b}{}^{\un d\un e}G^{\ov c\ov b}{}_{\un a}{}^{\ov a\un f}-D^{\ov c}F_{\un a}{}^{\un d\un e}G^{\ov a}{}_{\un b}{}^{\ov b\un f}\big)+G^{\ov a}{}_{\un b}{}^{\ov b}{}_{\un a}\big(-\tfrac{3}{16}G_{\un c}{}^{\un d\un e}+\tfrac{3}{16}G_{\un c}{}^{\un e\un d}+\tfrac{1}{2}G^{\un d}{}_{\un c}{}^{\un e}\big)+G^{\ov a}{}_{\un c}{}^{\ov b}{}_{\un a}\big(\tfrac{3}{16}G_{\un b}{}^{\un d\un e}-\tfrac{3}{16}G_{\un b}{}^{\un e\un d}-\tfrac{1}{2}G^{\un d}{}_{\un b}{}^{\un e}\big)+G_{\ov c\un a\un b}{}^{\un e}\big(\tilde G^{\ov a\ov b}{}_{\un c}{}^{\ov c\un d}-\tilde G^{\ov a\ov b\un d\ov c}{}_{\un c}+G^{\un d\ov c}{}_{\un c}{}^{\ov a\ov b}\big)+G_{\ov c\un a}{}^{\un d\un e}\big(-G^{\ov c\ov a}{}_{\un b}{}^{\ov b}{}_{\un c}+\tilde G^{\ov b\ov a}{}_{\un b}{}^{\ov c}{}_{\un c}-\tilde G^{\ov b\ov a}{}_{\un c}{}^{\ov c}{}_{\un b}\big)+F^{\ov b}{}_{\un c\un f}\big(-\tfrac{1}{2}F_{\un a}{}^{\un d\un e}G^{\ov a}{}_{\un b}{}^{\un f}+\tfrac{1}{2}F_{\un b}{}^{\un d\un e}G^{\ov a}{}_{\un a}{}^{\un f}\big)+F_{\un c}{}^{\un d\un e}\big(-\tfrac{1}{2}F^{\ov b}{}_{\un b\un f}G^{\ov a}{}_{\un a}{}^{\un f}+2F_{\ov c\un b\un f}G^{\ov c\ov b}{}_{\un a}{}^{\ov a\un f}\big)+F_{\un c\ov c\ov d}G^{\ov c}{}_{\un b}{}^{\ov d\un d}\{-\tfrac{1}{4}D_{\un a}F^{\un e\ov a\ov b}+\tfrac{1}{2}D^{\un e}F_{\un a}{}^{\ov a\ov b}\}+G_{\ov c}{}^{\ov b}{}_{\un a}{}^{\ov a\un d}\big(-2G^{\ov c}{}_{\un b\un c}{}^{\un e}%
+2G^{\ov c}{}_{\un c\un b}{}^{\un e}\big)+G^{\ov a\un d}{}_{\ov c\un b}\big(\tfrac{5}{4}G_{\un a}{}^{\ov b\un e\ov c}{}_{\un c}-2G^{\un e\ov b}{}_{\un a}{}^{\ov c}{}_{\un c}\big)+G^{\ov a\un d}{}_{\ov c\un c}\big(-\tfrac{5}{4}G_{\un a}{}^{\ov b\un e\ov c}{}_{\un b}+2G^{\un e\ov b}{}_{\un a}{}^{\ov c}{}_{\un b}\big)+G_{\ov c\un a\un c}{}^{\un e}\big(2G^{\ov c\ov b}{}_{\un b}{}^{\ov a\un d}-G^{\un d\ov c}{}_{\un b}{}^{\ov a\ov b}\big)+\tilde G_{\ov c\un a}{}^{\un d\un e}\big(-\tfrac{1}{2}\tilde G^{\ov a\ov b}{}_{\un b}{}^{\ov c}{}_{\un c}+\tfrac{1}{2}\tilde G^{\ov a\ov b}{}_{\un c}{}^{\ov c}{}_{\un b}\big)+F_{\ov c\un b\un f}D^{\ov c}F_{\un a}{}^{\un d\un e}G^{\ov a}{}_{\un c}{}^{\ov b\un f}\big]$\allowbreak\ 
$+G_{\ov a\ov b\ov c\un d}\big[F_{\ov d\un a}{}^{\un d}\big(F_{\un b}{}^{\ov a}{}_{\ov e}\{G^{\ov c\ov e\ov b\ov d}{}_{\un c}+G^{\ov d\ov e\ov b\ov c}{}_{\un c}\}+F_{\un c}{}^{\ov a}{}_{\ov e}\{-G^{\ov c\ov e\ov b\ov d}{}_{\un b}-G^{\ov d\ov e\ov b\ov c}{}_{\un b}\}+F^{\ov c}{}_{\un b\un e}G^{\ov d\ov a}{}_{\un c}{}^{\ov b\un e}-F^{\ov c}{}_{\un c\un e}G^{\ov d\ov a}{}_{\un b}{}^{\ov b\un e}+D^{\ov c}F_{\un b}{}^{\ov b}{}_{\ov e}G^{\ov a\ov e\ov d}{}_{\un c}-D^{\ov c}F_{\un c}{}^{\ov b}{}_{\ov e}G^{\ov a\ov e\ov d}{}_{\un b}+D^{\ov d}F^{\ov c}{}_{\un b\un e}G^{\ov a}{}_{\un c}{}^{\ov b\un e}-D^{\ov d}F^{\ov c}{}_{\un c\un e}G^{\ov a}{}_{\un b}{}^{\ov b\un e}+\tfrac{1}{2}D^{\ov d}F_{\un b}{}^{\ov c}{}_{\ov e}G^{\ov a\ov b\ov e}{}_{\un c}-\tfrac{1}{2}D^{\ov d}F_{\un c}{}^{\ov c}{}_{\ov e}G^{\ov a\ov b\ov e}{}_{\un b}-\tfrac{1}{2}D_{\ov e}F_{\un b}{}^{\ov a\ov b}G^{\ov c\ov e\ov d}{}_{\un c}+\tfrac{1}{2}D_{\ov e}F_{\un c}{}^{\ov a\ov b}G^{\ov c\ov e\ov d}{}_{\un b}\big)+G^{\ov a}{}_{\un b\ov d\un a}\big(-G^{\ov c\ov b\un d\ov d}{}_{\un c}+G^{\ov c\ov d\un d\ov b}{}_{\un c}+\tilde G^{\ov b\ov d}{}_{\un c}{}^{\ov c\un d}-\tfrac{1}{2}G_{\un c}{}^{\ov b\ov d\ov c\un d}+G^{\un d\ov b\ov d\ov c}{}_{\un c}-\tfrac{1}{2}G_{\un c}{}^{\ov c\un d\ov b\ov d}+G^{\un d\ov c}{}_{\un c}{}^{\ov b\ov d}\big)+G^{\ov c}{}_{\un b\ov d\un a}\big(G^{\ov d\ov b}{}_{\un c}{}^{\ov a\un d}-G^{\ov d\ov b\un d\ov a}{}_{\un c}+\tfrac{1}{2}\tilde G^{\ov a\ov b\un d\ov d}{}_{\un c}+\tfrac{1}{4}G_{\un c}{}^{\ov a\ov b\ov d\un d}-\tfrac{1}{2}G^{\un d\ov a\ov b\ov d}{}_{\un c}+\tfrac{1}{4}G_{\un c}{}^{\ov d\un d\ov a\ov b}-\tfrac{1}{2}G^{\un d\ov d}{}_{\un c}{}^{\ov a\ov b}\big)+F_{\ov d\un b}{}^{\un d}\big(-F^{\ov c}{}_{\un c\un e}G^{\ov d\ov b}{}_{\un a}{}^{\ov a\un e}-F^{\ov d}{}_{\un c\un e}G^{\ov c\ov b}{}_{\un a}{}^{\ov a\un e}%
-D^{\ov d}F^{\ov c}{}_{\un a\un e}G^{\ov a}{}_{\un c}{}^{\ov b\un e}-\tfrac{1}{2}D^{\ov d}F_{\un a}{}^{\ov c}{}_{\ov e}G^{\ov a\ov b\ov e}{}_{\un c}+\tfrac{1}{2}D^{\ov d}F_{\un c}{}^{\ov c}{}_{\ov e}G^{\ov a\ov b\ov e}{}_{\un a}\big)+F_{\ov d\un c}{}^{\un d}\big(F^{\ov c}{}_{\un b\un e}G^{\ov d\ov b}{}_{\un a}{}^{\ov a\un e}+F^{\ov d}{}_{\un b\un e}G^{\ov c\ov b}{}_{\un a}{}^{\ov a\un e}+D^{\ov d}F^{\ov c}{}_{\un a\un e}G^{\ov a}{}_{\un b}{}^{\ov b\un e}+\tfrac{1}{2}D^{\ov d}F_{\un a}{}^{\ov c}{}_{\ov e}G^{\ov a\ov b\ov e}{}_{\un b}-\tfrac{1}{2}D^{\ov d}F_{\un b}{}^{\ov c}{}_{\ov e}G^{\ov a\ov b\ov e}{}_{\un a}\big)+G^{\ov a}{}_{\un b\ov d\un c}\big(\tilde G^{\ov d\ov b}{}_{\un a}{}^{\ov c\un d}+\tfrac{1}{2}G_{\un a}{}^{\ov b\ov d\ov c\un d}-G^{\un d\ov b\ov d\ov c}{}_{\un a}+\tfrac{1}{2}G_{\un a}{}^{\ov c\un d\ov b\ov d}-G^{\un d\ov c}{}_{\un a}{}^{\ov b\ov d}\big)+G^{\ov c}{}_{\un b\ov d\un c}\big(-G^{\ov d\ov b}{}_{\un a}{}^{\ov a\un d}-\tfrac{1}{4}G_{\un a}{}^{\ov a\ov b\ov d\un d}+\tfrac{1}{2}G^{\un d\ov a\ov b\ov d}{}_{\un a}-\tfrac{1}{4}G_{\un a}{}^{\ov d\un d\ov a\ov b}+\tfrac{1}{2}G^{\un d\ov d}{}_{\un a}{}^{\ov a\ov b}\big)+G^{\ov c}{}_{\un c\ov d\un a}\big(-G^{\ov d\ov b}{}_{\un b}{}^{\ov a\un d}-\tfrac{1}{4}G_{\un b}{}^{\ov a\ov b\ov d\un d}+\tfrac{1}{2}G^{\un d\ov a\ov b\ov d}{}_{\un b}-\tfrac{1}{4}G_{\un b}{}^{\ov d\un d\ov a\ov b}+\tfrac{1}{2}G^{\un d\ov d}{}_{\un b}{}^{\ov a\ov b}\big)+G^{\ov c}{}_{\un c\ov d\un b}\big(G^{\ov d\ov b}{}_{\un a}{}^{\ov a\un d}+\tfrac{1}{4}G_{\un a}{}^{\ov a\ov b\ov d\un d}-\tfrac{1}{2}G^{\un d\ov a\ov b\ov d}{}_{\un a}+\tfrac{1}{4}G_{\un a}{}^{\ov d\un d\ov a\ov b}-\tfrac{1}{2}G^{\un d\ov d}{}_{\un a}{}^{\ov a\ov b}\big)+G^{\ov a}{}_{\un c\ov d\un a}\big(\tfrac{1}{2}G_{\un b}{}^{\ov b\ov d\ov c\un d}-G^{\un d\ov b\ov d\ov c}{}_{\un b}%
+\tfrac{1}{2}G_{\un b}{}^{\ov c\un d\ov b\ov d}-G^{\un d\ov c}{}_{\un b}{}^{\ov b\ov d}\big)+G^{\ov b}{}_{\un c\ov d\un b}\big(-\tfrac{1}{2}G_{\un a}{}^{\ov d\ov a\ov c\un d}+G^{\un d\ov d\ov a\ov c}{}_{\un a}-\tfrac{1}{2}G_{\un a}{}^{\ov c\un d\ov d\ov a}+G^{\un d\ov c}{}_{\un a}{}^{\ov d\ov a}\big)+F_{\ov d\un b\un e}G^{\ov a}{}_{\un c}{}^{\ov b\un e}\{-\tfrac{1}{2}D_{\un a}F^{\un d\ov c\ov d}+D^{\un d}F_{\un a}{}^{\ov c\ov d}\}+F_{\ov d\un c\un e}G^{\ov a}{}_{\un b}{}^{\ov b\un e}\{\tfrac{1}{2}D_{\un a}F^{\un d\ov c\ov d}-D^{\un d}F_{\un a}{}^{\ov c\ov d}\}+D^{\un d}F_{\un a}{}^{\ov b}{}_{\ov d}\big(F^{\ov c}{}_{\un b\un e}G^{\ov a}{}_{\un c}{}^{\ov d\un e}-F^{\ov c}{}_{\un c\un e}G^{\ov a}{}_{\un b}{}^{\ov d\un e}\big)+G^{\ov c\ov a\ov b}{}_{\ov d\un c}\big(\tfrac{1}{2}G^{\ov d}{}_{\un a\un b}{}^{\un d}-\tfrac{1}{2}G^{\ov d}{}_{\un b\un a}{}^{\un d}\big)+G_{\ov d}{}^{\ov a\ov b\ov c}{}_{\un a}\big(\tfrac{1}{2}G^{\ov d}{}_{\un b\un c}{}^{\un d}-\tfrac{1}{2}G^{\ov d}{}_{\un c\un b}{}^{\un d}\big)+G_{\ov d}{}^{\ov a\ov b\ov c}{}_{\un b}\big(-\tfrac{1}{2}G^{\ov d}{}_{\un a\un c}{}^{\un d}+\tfrac{1}{2}G^{\ov d}{}_{\un c\un a}{}^{\un d}\big)+G_{\ov d}{}^{\ov a\ov b\ov c}{}_{\un c}\big(\tfrac{1}{2}G^{\ov d}{}_{\un a\un b}{}^{\un d}-\tfrac{1}{2}G^{\ov d}{}_{\un b\un a}{}^{\un d}\big)+G^{\ov b}{}_{\ov d}{}^{\ov c}{}_{\un a}\big(G^{\un d\ov a}{}_{\un b}{}^{\ov d}{}_{\un c}-G^{\un d\ov a}{}_{\un c}{}^{\ov d}{}_{\un b}\big)+G_{\ov d}{}^{\ov b}{}_{\un a}{}^{\ov a}{}_{\un b}\big(G^{\ov c}{}_{\un c}{}^{\ov d\un d}-G^{\ov c\un d\ov d}{}_{\un c}\big)+G_{\ov d}{}^{\ov b}{}_{\un a}{}^{\ov a}{}_{\un c}\big(-G^{\ov c}{}_{\un b}{}^{\ov d\un d}+G^{\ov c\un d\ov d}{}_{\un b}\big)+G^{\ov b}{}_{\un c\ov d\un a}\big(G^{\ov c\ov d\un d\ov a}{}_{\un b}-\tilde G^{\ov d\ov a}{}_{\un b}{}^{\ov c\un d}\big)%
+G^{\ov b}{}_{\un c}{}^{\un d}\big(\tfrac{1}{2}G^{\ov a}{}_{\un a}{}^{\ov c}{}_{\un b}-\tfrac{1}{2}G^{\ov a}{}_{\un b}{}^{\ov c}{}_{\un a}\big)+G_{\un a}{}^{\un d}\big(-\tfrac{1}{4}G^{\ov c\ov b}{}_{\un b}{}^{\ov a}{}_{\un c}+\tfrac{1}{4}G^{\ov c\ov b}{}_{\un c}{}^{\ov a}{}_{\un b}\big)+\tfrac{1}{2}G^{\ov c\ov a\ov b}{}_{\ov d\un b}G^{\ov d}{}_{\un c\un a}{}^{\un d}-\tfrac{1}{4}G^{\ov c\ov b}{}_{\un a}{}^{\ov a}{}_{\un b}G_{\un c}{}^{\un d}+\tfrac{1}{4}G^{\ov c\ov b}{}_{\un a}{}^{\ov a}{}_{\un c}G_{\un b}{}^{\un d}+G^{\ov c}{}_{\ov d}{}^{\un d\ov a}{}_{\un c}G^{\ov b}{}_{\un a}{}^{\ov d}{}_{\un b}-\tilde G_{\ov d}{}^{\ov b}{}_{\un a}{}^{\ov c\un d}G^{\ov a}{}_{\un c}{}^{\ov d}{}_{\un b}+\tfrac{1}{4}G^{\ov a}{}_{\un b}{}^{\ov b}{}_{\un a}G^{\ov c}{}_{\un c}{}^{\un d}-\tfrac{1}{4}G^{\ov a}{}_{\un b}{}^{\ov b}{}_{\un c}G^{\ov c}{}_{\un a}{}^{\un d}\big]$\allowbreak\ 
$+G_{\ov a\un b\ov b\un d}\big[G_{\ov c\un e\un a}{}^{\un d}\big(F_{\un c}{}^{\un e}{}_{\un f}D^{\ov c}F^{\un f\ov a\ov b}-2G^{\ov c\ov a}{}_{\un c}{}^{\ov b\un e}+G^{\ov c\ov b}{}_{\un c}{}^{\ov a\un e}-G^{\ov c\ov b\un e\ov a}{}_{\un c}-\tilde G^{\ov a\ov b}{}_{\un c}{}^{\ov c\un e}+\tilde G^{\ov a\ov b\un e\ov c}{}_{\un c}+\tfrac{1}{2}G_{\un c}{}^{\ov a\ov b\ov c\un e}-G^{\un e\ov a\ov b\ov c}{}_{\un c}+\tfrac{1}{2}G_{\un c}{}^{\ov c\un e\ov a\ov b}-G^{\un e\ov c}{}_{\un c}{}^{\ov a\ov b}\big)+G^{\ov a}{}_{\ov c\ov d\un a}\big(\tfrac{1}{2}F^{\ov d}{}_{\un c\un e}D^{\un e}F^{\un d\ov b\ov c}-2G^{\ov d\ov b}{}_{\un c}{}^{\ov c\un d}+2G^{\ov d\ov b\un d\ov c}{}_{\un c}+2G^{\ov d\ov c}{}_{\un c}{}^{\ov b\un d}-2G^{\ov d\ov c\un d\ov b}{}_{\un c}-2G^{\un d\ov b\ov c\ov d}{}_{\un c}-G^{\un d\ov d}{}_{\un c}{}^{\ov b\ov c}\big)+G_{\ov c\un e\un c}{}^{\un d}\big(-F_{\un a}{}^{\un e}{}_{\un f}D^{\ov c}F^{\un f\ov a\ov b}-G^{\ov c\ov b}{}_{\un a}{}^{\ov a\un e}+\tilde G^{\ov a\ov b}{}_{\un a}{}^{\ov c\un e}-\tfrac{1}{2}G_{\un a}{}^{\ov a\ov b\ov c\un e}+G^{\un e\ov a\ov b\ov c}{}_{\un a}-\tfrac{1}{2}G_{\un a}{}^{\ov c\un e\ov a\ov b}+G^{\un e\ov c}{}_{\un a}{}^{\ov a\ov b}\big)+F_{\ov c}{}^{\un d}{}_{\un e}\big(F_{\ov d\un c}{}^{\un e}\{G^{\ov c\ov a\ov b\ov d}{}_{\un a}+G^{\ov d\ov a\ov b\ov c}{}_{\un a}\}+G^{\ov a\ov b}{}_{\ov d\un a}\{-\tfrac{1}{2}D_{\un c}F^{\un e\ov c\ov d}+D^{\un e}F_{\un c}{}^{\ov c\ov d}\}\big)+G^{\ov b}{}_{\ov c\ov d\un a}\big(-2G^{\ov d\ov a}{}_{\un c}{}^{\ov c\un d}-2G^{\ov d\ov a\un d\ov c}{}_{\un c}-2G^{\ov d\ov c}{}_{\un c}{}^{\ov a\un d}-G^{\ov d\ov c\un d\ov a}{}_{\un c}\big)+G_{\ov c}{}^{\ov a}{}_{\un c}{}^{\ov b}{}_{\un e}\big(-G^{\ov c}{}_{\un a}{}^{\un d\un e}-\tilde G^{\ov c}{}_{\un a}{}^{\un d\un e}-\tilde G^{\ov c\un d}{}_{\un a}{}^{\un e}%
+\tilde G^{\ov c\un e}{}_{\un a}{}^{\un d}\big)+G^{\ov a}{}_{\un c\ov c\un e}\big(\tfrac{3}{4}G_{\un a}{}^{\ov b\un d\ov c\un e}-\tfrac{3}{4}G_{\un a}{}^{\ov c\un e\ov b\un d}-2G^{\un d\ov b}{}_{\un a}{}^{\ov c\un e}+2G^{\un e\ov c}{}_{\un a}{}^{\ov b\un d}\big)+F_{\un a\un e\un f}\big(F_{\ov c\un c}{}^{\un d}\{-2G^{\ov c\ov a\un e\ov b\un f}+2G^{\ov c\ov b\un e\ov a\un f}\}+D_{\ov c}F_{\un c}{}^{\ov a\ov b}G^{\ov c\un e\un d\un f}\big)+G^{\ov a}{}_{\un a\un e}\big(\tfrac{1}{2}G^{\ov b}{}_{\un c}{}^{\un d\un e}-\tfrac{1}{2}G^{\ov b\un d}{}_{\un c}{}^{\un e}-\tfrac{1}{2}\tilde G^{\ov b\un e}{}_{\un c}{}^{\un d}\big)+G_{\ov c\un a}{}^{\un d}{}_{\un e}\big(-G^{\ov c\ov b\un e\ov a}{}_{\un c}-\tilde G^{\ov a\ov b}{}_{\un c}{}^{\ov c\un e}-\tilde G^{\ov a\ov b\un e\ov c}{}_{\un c}\big)+F_{\un a}{}^{\un d}{}_{\un e}G^{\un e}{}_{\un f}\{-\tfrac{1}{4}D_{\un c}F^{\un f\ov a\ov b}+\tfrac{1}{2}D^{\un f}F_{\un c}{}^{\ov a\ov b}\}+G_{\ov c\ov d}{}^{\ov a}{}_{\un c}\big(-G^{\ov b\ov d}{}_{\un a}{}^{\ov c\un d}+\tfrac{1}{2}\tilde G^{\ov c\ov d}{}_{\un a}{}^{\ov b\un d}\big)+G_{\ov c\ov d\ov e\un a}\big(-\tfrac{1}{4}F_{\un c}{}^{\ov a\ov b}D^{\ov e}F^{\un d\ov c\ov d}+\tfrac{3}{2}F_{\un c}{}^{\ov a\ov d}D^{\ov e}F^{\un d\ov b\ov c}\big)+G^{\ov a}{}_{\un c\un e}\big(\tfrac{1}{2}G^{\ov b\un d}{}_{\un a}{}^{\un e}+\tfrac{1}{2}\tilde G^{\ov b\un e}{}_{\un a}{}^{\un d}\big)+G^{\ov b}{}_{\un a\un e}\big(\tfrac{1}{2}G^{\ov a}{}_{\un c}{}^{\un d\un e}+\tfrac{1}{2}G^{\ov a\un d}{}_{\un c}{}^{\un e}\big)+F_{\ov c\un c}{}^{\un d}F^{\ov c}{}_{\un e\un f}G^{\un f\ov a}{}_{\un a}{}^{\ov b\un e}+G_{\ov c}{}^{\ov a\ov b}{}_{\ov d}{}^{\un d}G^{\ov c}{}_{\un a}{}^{\ov d}{}_{\un c}+\tfrac{1}{2}G^{\ov a\ov b}{}_{\ov c\un a}G^{\ov c}{}_{\un c}{}^{\un d}-\tfrac{1}{2}G^{\ov a\ov b}{}_{\ov c\un c}G^{\ov c}{}_{\un a}{}^{\un d}%
-2G^{\ov a}{}_{\ov c\ov d\un c}G^{\ov d\ov c}{}_{\un a}{}^{\ov b\un d}+2G^{\ov b}{}_{\ov c\ov d\un c}G^{\ov d\ov c}{}_{\un a}{}^{\ov a\un d}-G_{\ov c\ov d}{}^{\ov b}{}_{\un c}G^{\ov a\ov d}{}_{\un a}{}^{\ov c\un d}+G_{\ov c}{}^{\ov a}{}_{\un a}{}^{\ov b}{}_{\un e}\tilde G^{\ov c\un d}{}_{\un c}{}^{\un e}+\tfrac{1}{2}G^{\ov a\un d}{}_{\un e}G^{\ov b}{}_{\un c\un a}{}^{\un e}-\tfrac{1}{2}G^{\ov b}{}_{\un c\un e}G^{\ov a\un d}{}_{\un a}{}^{\un e}-\tfrac{1}{2}G^{\ov b\un d}{}_{\un e}G^{\ov a}{}_{\un c\un a}{}^{\un e}\big]$\allowbreak\ 
$+G_{\ov a\un c\ov b\un d}\big[G_{\ov c\un e\un a}{}^{\un d}\big(-F_{\un b}{}^{\un e}{}_{\un f}D^{\ov c}F^{\un f\ov a\ov b}+2G^{\ov c\ov a}{}_{\un b}{}^{\ov b\un e}-G^{\ov c\ov b}{}_{\un b}{}^{\ov a\un e}+G^{\ov c\ov b\un e\ov a}{}_{\un b}+\tilde G^{\ov a\ov b}{}_{\un b}{}^{\ov c\un e}-\tilde G^{\ov a\ov b\un e\ov c}{}_{\un b}-\tfrac{1}{2}G_{\un b}{}^{\ov a\ov b\ov c\un e}+G^{\un e\ov a\ov b\ov c}{}_{\un b}-\tfrac{1}{2}G_{\un b}{}^{\ov c\un e\ov a\ov b}+G^{\un e\ov c}{}_{\un b}{}^{\ov a\ov b}\big)+G^{\ov a}{}_{\ov c\ov d\un a}\big(-\tfrac{1}{2}F^{\ov d}{}_{\un b\un e}D^{\un e}F^{\un d\ov b\ov c}+2G^{\ov d\ov b}{}_{\un b}{}^{\ov c\un d}-2G^{\ov d\ov b\un d\ov c}{}_{\un b}-2G^{\ov d\ov c}{}_{\un b}{}^{\ov b\un d}+2G^{\ov d\ov c\un d\ov b}{}_{\un b}+2G^{\un d\ov b\ov c\ov d}{}_{\un b}+G^{\un d\ov d}{}_{\un b}{}^{\ov b\ov c}\big)+G_{\ov c\un e\un b}{}^{\un d}\big(F_{\un a}{}^{\un e}{}_{\un f}D^{\ov c}F^{\un f\ov a\ov b}+G^{\ov c\ov b}{}_{\un a}{}^{\ov a\un e}-\tilde G^{\ov a\ov b}{}_{\un a}{}^{\ov c\un e}+\tfrac{1}{2}G_{\un a}{}^{\ov a\ov b\ov c\un e}-G^{\un e\ov a\ov b\ov c}{}_{\un a}+\tfrac{1}{2}G_{\un a}{}^{\ov c\un e\ov a\ov b}-G^{\un e\ov c}{}_{\un a}{}^{\ov a\ov b}\big)+F_{\ov c}{}^{\un d}{}_{\un e}\big(F_{\ov d\un b}{}^{\un e}\{-G^{\ov c\ov a\ov b\ov d}{}_{\un a}-G^{\ov d\ov a\ov b\ov c}{}_{\un a}\}+G^{\ov a\ov b}{}_{\ov d\un a}\{\tfrac{1}{2}D_{\un b}F^{\un e\ov c\ov d}-D^{\un e}F_{\un b}{}^{\ov c\ov d}\}\big)+G^{\ov b}{}_{\ov c\ov d\un a}\big(2G^{\ov d\ov a}{}_{\un b}{}^{\ov c\un d}+2G^{\ov d\ov a\un d\ov c}{}_{\un b}+2G^{\ov d\ov c}{}_{\un b}{}^{\ov a\un d}+G^{\ov d\ov c\un d\ov a}{}_{\un b}\big)+F_{\un a\un e\un f}\big(F_{\ov c\un b}{}^{\un d}\{2G^{\ov c\ov a\un e\ov b\un f}-2G^{\ov c\ov b\un e\ov a\un f}\}-D_{\ov c}F_{\un b}{}^{\ov a\ov b}G^{\ov c\un e\un d\un f}\big)%
+G_{\ov c}{}^{\ov a}{}_{\un b}{}^{\ov b}{}_{\un e}\big(\tilde G^{\ov c}{}_{\un a}{}^{\un d\un e}+\tilde G^{\ov c\un d}{}_{\un a}{}^{\un e}-\tilde G^{\ov c\un e}{}_{\un a}{}^{\un d}\big)+G^{\ov a}{}_{\un a\un e}\big(-\tfrac{1}{2}G^{\ov b}{}_{\un b}{}^{\un d\un e}+\tfrac{1}{2}G^{\ov b\un d}{}_{\un b}{}^{\un e}+\tfrac{1}{2}\tilde G^{\ov b\un e}{}_{\un b}{}^{\un d}\big)+G^{\ov a}{}_{\un b\un e}\big(\tfrac{1}{2}G^{\ov b}{}_{\un a}{}^{\un d\un e}-\tfrac{1}{2}G^{\ov b\un d}{}_{\un a}{}^{\un e}-\tfrac{1}{2}\tilde G^{\ov b\un e}{}_{\un a}{}^{\un d}\big)+F_{\un a}{}^{\un d}{}_{\un e}G^{\un e}{}_{\un f}\{\tfrac{1}{4}D_{\un b}F^{\un f\ov a\ov b}-\tfrac{1}{2}D^{\un f}F_{\un b}{}^{\ov a\ov b}\}+G_{\ov c\ov d}{}^{\ov a}{}_{\un b}\big(G^{\ov b\ov d}{}_{\un a}{}^{\ov c\un d}-\tfrac{1}{2}\tilde G^{\ov c\ov d}{}_{\un a}{}^{\ov b\un d}\big)+G^{\ov a\un d}{}_{\un e}\big(\tfrac{1}{2}G^{\ov b}{}_{\un a\un b}{}^{\un e}-\tfrac{1}{2}G^{\ov b}{}_{\un b\un a}{}^{\un e}\big)+G^{\ov b}{}_{\un a\un e}\big(-\tfrac{1}{2}G^{\ov a}{}_{\un b}{}^{\un d\un e}-\tfrac{1}{2}G^{\ov a\un d}{}_{\un b}{}^{\un e}\big)+G^{\ov b}{}_{\un b\un e}\big(\tfrac{1}{2}G^{\ov a}{}_{\un a}{}^{\un d\un e}+\tfrac{1}{2}G^{\ov a\un d}{}_{\un a}{}^{\un e}\big)+G^{\ov b\un d}{}_{\un e}\big(-\tfrac{1}{2}G^{\ov a}{}_{\un a\un b}{}^{\un e}+\tfrac{1}{2}G^{\ov a}{}_{\un b\un a}{}^{\un e}\big)+\tfrac{3}{2}F_{\un b}{}^{\ov a}{}_{\ov c}D_{\ov d}F^{\un d\ov b}{}_{\ov e}G^{\ov c\ov e\ov d}{}_{\un a}-F_{\ov c\un b}{}^{\un d}F^{\ov c}{}_{\un e\un f}G^{\un f\ov a}{}_{\un a}{}^{\ov b\un e}+G_{\ov c}{}^{\ov a\ov b}{}_{\ov d}{}^{\un d}G^{\ov c}{}_{\un b}{}^{\ov d}{}_{\un a}-\tfrac{1}{2}G^{\ov a\ov b}{}_{\ov c\un a}G^{\ov c}{}_{\un b}{}^{\un d}+\tfrac{1}{2}G^{\ov a\ov b}{}_{\ov c\un b}G^{\ov c}{}_{\un a}{}^{\un d}+2G^{\ov a}{}_{\ov c\ov d\un b}G^{\ov d\ov c}{}_{\un a}{}^{\ov b\un d}%
-2G^{\ov b}{}_{\ov c\ov d\un b}G^{\ov d\ov c}{}_{\un a}{}^{\ov a\un d}+G_{\ov c\ov d}{}^{\ov b}{}_{\un b}G^{\ov a\ov d}{}_{\un a}{}^{\ov c\un d}-G_{\ov c}{}^{\ov a}{}_{\un a}{}^{\ov b}{}_{\un e}\tilde G^{\ov c\un d}{}_{\un b}{}^{\un e}\big]$\allowbreak\ 
$+G_{\un d\un e}\big[F_{\ov a}{}^{\un e}{}_{\un f}\big(D_{\un a}F^{\un f\ov a}{}_{\ov b}\{\tfrac{1}{4}G^{\ov b}{}_{\un b\un c}{}^{\un d}-\tfrac{1}{4}G^{\ov b}{}_{\un c\un b}{}^{\un d}\}+D_{\un b}F^{\un f\ov a}{}_{\ov b}\{-\tfrac{1}{4}G^{\ov b}{}_{\un a\un c}{}^{\un d}+\tfrac{1}{4}G^{\ov b}{}_{\un c\un a}{}^{\un d}\}+D_{\un c}F^{\un f\ov a}{}_{\ov b}\{\tfrac{1}{4}G^{\ov b}{}_{\un a\un b}{}^{\un d}-\tfrac{1}{4}G^{\ov b}{}_{\un b\un a}{}^{\un d}\}+D^{\un f}F_{\un a}{}^{\ov a}{}_{\ov b}\{-\tfrac{1}{2}G^{\ov b}{}_{\un b\un c}{}^{\un d}+\tfrac{1}{2}G^{\ov b}{}_{\un c\un b}{}^{\un d}\}+D^{\un f}F_{\un b}{}^{\ov a}{}_{\ov b}\{\tfrac{1}{2}G^{\ov b}{}_{\un a\un c}{}^{\un d}-\tfrac{1}{2}G^{\ov b}{}_{\un c\un a}{}^{\un d}\}+D^{\un f}F_{\un c}{}^{\ov a}{}_{\ov b}\{-\tfrac{1}{2}G^{\ov b}{}_{\un a\un b}{}^{\un d}+\tfrac{1}{2}G^{\ov b}{}_{\un b\un a}{}^{\un d}\}+D_{\ov b}F^{\ov a}{}_{\un a}{}^{\un d}\{-\tfrac{1}{2}G^{\ov b}{}_{\un b\un c}{}^{\un f}+\tfrac{1}{2}G^{\ov b}{}_{\un c\un b}{}^{\un f}\}+\tfrac{1}{2}D_{\ov b}F^{\ov a}{}_{\un b}{}^{\un d}G^{\ov b}{}_{\un a\un c}{}^{\un f}\big)+F_{\ov a\un b}{}^{\un e}\big(F^{\ov a}{}_{\un c\un f}\{-\tfrac{1}{8}G_{\un a}{}^{\un d\un f}+\tfrac{1}{4}G^{\un d}{}_{\un a}{}^{\un f}\}+G_{\ov b\ov c}{}^{\ov a}{}_{\un a}\{\tfrac{1}{8}D_{\un c}F^{\un d\ov b\ov c}-\tfrac{1}{4}D^{\un d}F_{\un c}{}^{\ov b\ov c}\}+G_{\ov b\un f\un a}{}^{\un d}\{\tfrac{1}{4}D_{\un c}F^{\un f\ov a\ov b}-\tfrac{1}{2}D^{\un f}F_{\un c}{}^{\ov a\ov b}\}-\tfrac{1}{4}F_{\un a}{}^{\un d}{}_{\un f}G^{\ov a}{}_{\un c}{}^{\un f}+\tfrac{1}{4}F_{\un c}{}^{\un d}{}_{\un f}G^{\ov a}{}_{\un a}{}^{\un f}+\tfrac{1}{2}D_{\ov b}F_{\ov c\un a}{}^{\un d}G^{\ov a\ov c\ov b}{}_{\un c}\big)+F_{\ov a\un c}{}^{\un e}\big(F^{\ov a}{}_{\un b\un f}\{\tfrac{1}{8}G_{\un a}{}^{\un d\un f}-\tfrac{1}{4}G^{\un d}{}_{\un a}{}^{\un f}\}%
+G_{\ov b\ov c}{}^{\ov a}{}_{\un a}\{-\tfrac{1}{8}D_{\un b}F^{\un d\ov b\ov c}+\tfrac{1}{4}D^{\un d}F_{\un b}{}^{\ov b\ov c}\}+G_{\ov b\un f\un a}{}^{\un d}\{-\tfrac{1}{4}D_{\un b}F^{\un f\ov a\ov b}+\tfrac{1}{2}D^{\un f}F_{\un b}{}^{\ov a\ov b}\}+\tfrac{1}{4}F_{\un a}{}^{\un d}{}_{\un f}G^{\ov a}{}_{\un b}{}^{\un f}-\tfrac{1}{4}F_{\un b}{}^{\un d}{}_{\un f}G^{\ov a}{}_{\un a}{}^{\un f}-\tfrac{1}{2}D_{\ov b}F_{\ov c\un a}{}^{\un d}G^{\ov a\ov c\ov b}{}_{\un b}\big)+G_{\ov a\un b\ov b\un c}\big(-\tfrac{5}{16}G_{\un a}{}^{\ov a\un d\ov b\un e}+\tfrac{5}{16}G_{\un a}{}^{\ov b\un e\ov a\un d}+\tfrac{1}{2}G^{\un d\ov a}{}_{\un a}{}^{\ov b\un e}-\tfrac{1}{2}G^{\un d\ov b}{}_{\un a}{}^{\ov a\un e}\big)+F_{\ov a\un a\un f}\big(-\tfrac{1}{2}D^{\ov a}F_{\ov b\un b}{}^{\un e}G^{\ov b}{}_{\un c}{}^{\un d\un f}+\tfrac{1}{2}D^{\ov a}F_{\ov b\un c}{}^{\un e}G^{\ov b}{}_{\un b}{}^{\un d\un f}\big)+F_{\ov a\un b\un f}\big(\tfrac{1}{2}D^{\ov a}F_{\ov b\un a}{}^{\un d}G^{\ov b}{}_{\un c}{}^{\un e\un f}-\tfrac{1}{2}D^{\ov a}F_{\ov b\un c}{}^{\un e}G^{\ov b}{}_{\un a}{}^{\un d\un f}\big)+F_{\ov a\un c\un f}\big(-\tfrac{1}{2}D^{\ov a}F_{\ov b\un a}{}^{\un d}G^{\ov b}{}_{\un b}{}^{\un e\un f}+\tfrac{1}{2}D^{\ov a}F_{\ov b\un b}{}^{\un d}G^{\ov b}{}_{\un a}{}^{\un e\un f}\big)+G_{\ov a\un a\ov b\un b}\big(-\tfrac{5}{16}G_{\un c}{}^{\ov a\un e\ov b\un d}+\tfrac{1}{2}G^{\un d\ov a}{}_{\un c}{}^{\ov b\un e}\big)+G_{\ov a\un a\ov b\un c}\big(\tfrac{5}{16}G_{\un b}{}^{\ov a\un e\ov b\un d}-\tfrac{1}{2}G^{\un d\ov a}{}_{\un b}{}^{\ov b\un e}\big)+G_{\ov a\un a}{}^{\un e}\big(-\tfrac{1}{4}G^{\ov a}{}_{\un b\un c}{}^{\un d}+\tfrac{1}{4}G^{\ov a}{}_{\un c\un b}{}^{\un d}\big)+G_{\ov a\un b}{}^{\un e}\big(\tfrac{1}{4}G^{\ov a}{}_{\un a\un c}{}^{\un d}-\tfrac{1}{4}G^{\ov a}{}_{\un c\un a}{}^{\un d}\big)+G_{\ov a\un c}{}^{\un e}\big(-\tfrac{1}{4}G^{\ov a}{}_{\un a\un b}{}^{\un d}%
+\tfrac{1}{4}G^{\ov a}{}_{\un b\un a}{}^{\un d}\big)\big]$\allowbreak\ 
$+G_{\ov a\un d\un e}\big[F^{\ov a\un e}{}_{\un f}\big(F_{\ov b\un c}{}^{\un f}\{-\tfrac{1}{2}G^{\ov b}{}_{\un a\un b}{}^{\un d}+\tfrac{1}{2}G^{\ov b}{}_{\un b\un a}{}^{\un d}\}-\tfrac{1}{2}F_{\ov b\un b}{}^{\un f}G^{\ov b}{}_{\un c\un a}{}^{\un d}\big)+F_{\ov b}{}^{\un e}{}_{\un f}\big(F^{\ov a}{}_{\un c}{}^{\un f}\{-\tfrac{1}{2}G^{\ov b}{}_{\un a\un b}{}^{\un d}+\tfrac{1}{2}G^{\ov b}{}_{\un b\un a}{}^{\un d}\}-\tfrac{1}{2}F^{\ov a}{}_{\un b}{}^{\un f}G^{\ov b}{}_{\un c\un a}{}^{\un d}\big)+G^{\ov a}{}_{\un a\ov b\un b}\big(-\tfrac{1}{2}G^{\ov b}{}_{\un c}{}^{\un d\un e}+\tfrac{1}{2}G^{\ov b\un d}{}_{\un c}{}^{\un e}+\tfrac{1}{2}\tilde G^{\ov b\un e}{}_{\un c}{}^{\un d}\big)+G^{\ov a}{}_{\un a\ov b\un c}\big(\tfrac{1}{2}G^{\ov b}{}_{\un b}{}^{\un d\un e}-\tfrac{1}{2}G^{\ov b\un d}{}_{\un b}{}^{\un e}-\tfrac{1}{2}\tilde G^{\ov b\un e}{}_{\un b}{}^{\un d}\big)+G^{\ov a}{}_{\un b\ov b\un a}\big(\tfrac{1}{2}G^{\ov b}{}_{\un c}{}^{\un d\un e}-\tfrac{1}{2}G^{\ov b\un d}{}_{\un c}{}^{\un e}-\tfrac{1}{2}\tilde G^{\ov b\un e}{}_{\un c}{}^{\un d}\big)+G^{\ov a}{}_{\un b\ov b\un c}\big(-\tfrac{1}{2}G^{\ov b}{}_{\un a}{}^{\un d\un e}+\tfrac{1}{2}G^{\ov b\un d}{}_{\un a}{}^{\un e}+\tfrac{1}{2}\tilde G^{\ov b\un e}{}_{\un a}{}^{\un d}\big)+G^{\ov a}{}_{\un c\ov b\un b}\big(\tfrac{1}{2}G^{\ov b}{}_{\un a}{}^{\un d\un e}-\tfrac{1}{2}G^{\ov b\un d}{}_{\un a}{}^{\un e}-\tfrac{1}{2}\tilde G^{\ov b\un e}{}_{\un a}{}^{\un d}\big)+G_{\un a}{}^{\un d}\big(-\tfrac{1}{8}G^{\ov a}{}_{\un b\un c}{}^{\un e}+\tfrac{1}{8}G^{\ov a}{}_{\un c\un b}{}^{\un e}\big)+G_{\un b}{}^{\un d}\big(\tfrac{1}{8}G^{\ov a}{}_{\un a\un c}{}^{\un e}-\tfrac{1}{8}G^{\ov a}{}_{\un c\un a}{}^{\un e}\big)+G_{\un c}{}^{\un d}\big(-\tfrac{1}{8}G^{\ov a}{}_{\un a\un b}{}^{\un e}+\tfrac{1}{8}G^{\ov a}{}_{\un b\un a}{}^{\un e}\big)%
+\tfrac{1}{2}G^{\ov a}{}_{\un c\ov b\un a}\tilde G^{\ov b\un e}{}_{\un b}{}^{\un d}\big]$\allowbreak\ 
$+G_{\ov a\ov b\ov c\un a}\big[F^{\ov c}{}_{\un d\un e}\big(-F_{\un b}{}^{\ov b}{}_{\ov d}G^{\un e\ov a}{}_{\un c}{}^{\ov d\un d}+F_{\un c}{}^{\ov b}{}_{\ov d}G^{\un e\ov a}{}_{\un b}{}^{\ov d\un d}-F_{\ov d\un b}{}^{\un e}G^{\ov d\ov a}{}_{\un c}{}^{\ov b\un d}+F_{\ov d\un c}{}^{\un e}G^{\ov d\ov a}{}_{\un b}{}^{\ov b\un d}\big)+F^{\ov b}{}_{\un d\un e}\big(-\tfrac{1}{2}F^{\ov c}{}_{\un b}{}^{\un e}G^{\ov a}{}_{\un c}{}^{\un d}+\tfrac{1}{2}F^{\ov c}{}_{\un c}{}^{\un e}G^{\ov a}{}_{\un b}{}^{\un d}\big)+F_{\ov d\un d\un e}\big(-F^{\ov c}{}_{\un b}{}^{\un e}G^{\ov d\ov a}{}_{\un c}{}^{\ov b\un d}+F^{\ov c}{}_{\un c}{}^{\un e}G^{\ov d\ov a}{}_{\un b}{}^{\ov b\un d}\big)+G_{\ov d}{}^{\ov a\ov b}{}_{\ov e\un b}\big(-\tfrac{1}{2}G^{\ov c\ov d\ov e}{}_{\un c}-\tfrac{1}{2}G^{\ov c\ov e\ov d}{}_{\un c}\big)+G_{\ov d}{}^{\ov a\ov b}{}_{\ov e\un c}\big(\tfrac{1}{2}G^{\ov c\ov d\ov e}{}_{\un b}+\tfrac{1}{2}G^{\ov c\ov e\ov d}{}_{\un b}\big)+G^{\ov a}{}_{\ov d\ov e\un b}\big(2G^{\ov c\ov d\ov b\ov e}{}_{\un c}+2G^{\ov e\ov d\ov b\ov c}{}_{\un c}\big)+G^{\ov a}{}_{\ov d\ov e\un c}\big(-2G^{\ov c\ov d\ov b\ov e}{}_{\un b}-2G^{\ov e\ov d\ov b\ov c}{}_{\un b}\big)+G_{\ov d\ov e}{}^{\ov a}{}_{\un b}\big(-\tfrac{1}{2}G^{\ov b\ov d\ov e\ov c}{}_{\un c}-\tfrac{1}{2}G^{\ov c\ov d\ov e\ov b}{}_{\un c}\big)+G_{\ov d\ov e}{}^{\ov a}{}_{\un c}\big(\tfrac{1}{2}G^{\ov b\ov d\ov e\ov c}{}_{\un b}+\tfrac{1}{2}G^{\ov c\ov d\ov e\ov b}{}_{\un b}\big)+G^{\ov c\ov a}{}_{\un d\ov d\un e}\big(2F_{\un b}{}^{\ov b\ov d}F_{\un c}{}^{\un d\un e}-2F_{\un b}{}^{\un d\un e}F_{\un c}{}^{\ov b\ov d}\big)+G_{\un b\un d}\big(\tfrac{1}{4}G^{\ov c\ov b}{}_{\un c}{}^{\ov a\un d}-\tfrac{1}{4}G^{\ov c\ov b\un d\ov a}{}_{\un c}\big)+G_{\un c\un d}\big(-\tfrac{1}{4}G^{\ov c\ov b}{}_{\un b}{}^{\ov a\un d}+\tfrac{1}{4}G^{\ov c\ov b\un d\ov a}{}_{\un b}\big)\big]$\allowbreak\ 
$+G_{\ov a\ov b\un d\ov c\un e}\big[F^{\ov a\un d\un e}\big(F_{\un c}{}^{\ov c}{}_{\ov d}\{G^{\ov b}{}_{\un a}{}^{\ov d}{}_{\un b}-G^{\ov b}{}_{\un b}{}^{\ov d}{}_{\un a}\}-F_{\un b}{}^{\ov c}{}_{\ov d}G^{\ov b}{}_{\un a}{}^{\ov d}{}_{\un c}\big)+G^{\ov b}{}_{\un a}{}^{\ov c}{}_{\un b}\big(-G^{\ov a}{}_{\un c}{}^{\un d\un e}+G^{\ov a\un d}{}_{\un c}{}^{\un e}+\tilde G^{\ov a\un e}{}_{\un c}{}^{\un d}\big)+G^{\ov b}{}_{\un a}{}^{\ov c}{}_{\un c}\big(G^{\ov a}{}_{\un b}{}^{\un d\un e}-G^{\ov a\un d}{}_{\un b}{}^{\un e}-\tilde G^{\ov a\un e}{}_{\un b}{}^{\un d}\big)+G^{\ov b}{}_{\un b}{}^{\ov c}{}_{\un a}\big(G^{\ov a}{}_{\un c}{}^{\un d\un e}-G^{\ov a\un d}{}_{\un c}{}^{\un e}-\tilde G^{\ov a\un e}{}_{\un c}{}^{\un d}\big)+G^{\ov b}{}_{\un b}{}^{\ov c}{}_{\un c}\big(-G^{\ov a}{}_{\un a}{}^{\un d\un e}+\tilde G^{\ov a\un e}{}_{\un a}{}^{\un d}\big)+G^{\ov b}{}_{\un c}{}^{\ov c}{}_{\un a}\tilde G^{\ov a\un e}{}_{\un b}{}^{\un d}-G^{\ov b}{}_{\un c}{}^{\ov c}{}_{\un b}\tilde G^{\ov a\un e}{}_{\un a}{}^{\un d}\big]$\allowbreak\ 
$+G_{\ov a\ov b\ov c\un b}\big[G_{\ov d}{}^{\ov a\ov b}{}_{\ov e\un a}\big(\tfrac{1}{2}G^{\ov c\ov d\ov e}{}_{\un c}+\tfrac{1}{2}G^{\ov c\ov e\ov d}{}_{\un c}\big)+G_{\ov d\ov e}{}^{\ov b}{}_{\un c}\big(\tfrac{1}{2}G^{\ov a\ov d\ov e\ov c}{}_{\un a}+\tfrac{1}{2}G^{\ov c\ov d\ov e\ov a}{}_{\un a}\big)-\tfrac{1}{2}F^{\ov b}{}_{\un d\un e}F^{\ov c}{}_{\un c}{}^{\un e}G^{\ov a}{}_{\un a}{}^{\un d}+2G^{\ov c\ov a}{}_{\ov d\ov e\un a}G^{\ov b\ov d\ov e}{}_{\un c}+2G_{\ov d\ov e}{}^{\ov b\ov c}{}_{\un a}G^{\ov a\ov e\ov d}{}_{\un c}+\tfrac{1}{4}G^{\ov c\ov b}{}_{\un a}{}^{\ov a}{}_{\un d}G_{\un c}{}^{\un d}+\tfrac{1}{4}G^{\ov c\ov b}{}_{\un d}{}^{\ov a}{}_{\un c}G_{\un a}{}^{\un d}\big]$\allowbreak\ 
$+G_{\ov a\un a\un d\un e}\big[G^{\un e}{}_{\un f}{}^{\un d}\big(-\tfrac{1}{2}G^{\ov a}{}_{\un b\un c}{}^{\un f}+\tfrac{1}{2}G^{\ov a}{}_{\un c\un b}{}^{\un f}\big)-\tfrac{1}{8}G^{\ov a}{}_{\un b}{}^{\un d}G_{\un c}{}^{\un e}+\tfrac{1}{8}G^{\ov a}{}_{\un c}{}^{\un d}G_{\un b}{}^{\un e}+\tfrac{1}{4}G^{\ov a}{}_{\un b}{}^{\un e}{}_{\un f}G_{\un c}{}^{\un f\un d}-\tfrac{1}{4}G^{\ov a}{}_{\un c}{}^{\un e}{}_{\un f}G_{\un b}{}^{\un f\un d}\big]$\allowbreak\ 
$+G_{\ov a\un a\un d}\big[G_{\un b\un e}\big(-\tfrac{1}{8}G^{\ov a}{}_{\un c}{}^{\un d\un e}-\tfrac{1}{8}G^{\ov a\un e}{}_{\un c}{}^{\un d}\big)+G_{\un c\un e}\big(\tfrac{1}{8}G^{\ov a}{}_{\un b}{}^{\un d\un e}+\tfrac{1}{8}G^{\ov a\un e}{}_{\un b}{}^{\un d}\big)+\tfrac{1}{2}F_{\ov b\un b\un e}F_{\ov c}{}^{\un d\un e}G^{\ov a\ov c\ov b}{}_{\un c}\big]$\allowbreak\ 
$+G_{\un a\un d}\big[G_{\ov a\un b\un e}\big(-\tfrac{1}{8}G^{\ov a}{}_{\un c}{}^{\un d\un e}+\tfrac{1}{8}G^{\ov a\un d}{}_{\un c}{}^{\un e}\big)+G_{\ov a\un c\un e}\big(\tfrac{1}{8}G^{\ov a}{}_{\un b}{}^{\un d\un e}-\tfrac{1}{8}G^{\ov a\un d}{}_{\un b}{}^{\un e}\big)-\tfrac{1}{4}G_{\ov a\ov b\ov c\un c}G^{\ov c\ov b\un d\ov a}{}_{\un b}\big]$\allowbreak\ 
$+G_{\ov a\un d\un a\un e}\big[G^{\un d\un e}{}_{\un f}\big(\tfrac{1}{2}G^{\ov a}{}_{\un b\un c}{}^{\un f}-\tfrac{1}{2}G^{\ov a}{}_{\un c\un b}{}^{\un f}\big)-\tfrac{1}{8}G^{\ov a}{}_{\un b}{}^{\un e}G_{\un c}{}^{\un d}+\tfrac{1}{8}G^{\ov a}{}_{\un c}{}^{\un e}G_{\un b}{}^{\un d}\big]$\allowbreak\ 
$+G_{\un d\un e\un f}\big[-\tfrac{1}{2}G_{\ov a\un b\un a}{}^{\un f}G^{\ov a\un d}{}_{\un c}{}^{\un e}+\tfrac{1}{2}G_{\ov a\un c\un a}{}^{\un f}G^{\ov a\un d}{}_{\un b}{}^{\un e}\big]$\allowbreak\ 
$-\tfrac{1}{4}G_{\ov a\ov b\ov c\un c}G^{\ov c\ov b}{}_{\un a}{}^{\ov a}{}_{\un d}G_{\un b}{}^{\un d}$
\end{flushleft}

\medskip\noindent\textit{Terms with 7 fluxes and 0 derivatives (372 terms).}\nopagebreak
\begin{flushleft}\scriptsize
$G_{\ov a\un d\ov b\un e}\big[F_{\un f}{}^{\ov a\ov b}\big(G_{\ov c\un b\un a}{}^{\un d}\{G^{\ov c}{}_{\un c}{}^{\un e\un f}-G^{\ov c\un e}{}_{\un c}{}^{\un f}+\tfrac{1}{2}\tilde G^{\ov c}{}_{\un c}{}^{\un e\un f}-\tilde G^{\ov c\un f}{}_{\un c}{}^{\un e}\}+G_{\ov c\un c\un a}{}^{\un d}\{-G^{\ov c}{}_{\un b}{}^{\un e\un f}+G^{\ov c\un e}{}_{\un b}{}^{\un f}-\tfrac{1}{2}\tilde G^{\ov c}{}_{\un b}{}^{\un e\un f}+\tilde G^{\ov c\un f}{}_{\un b}{}^{\un e}\}+G_{\ov c\un a\un b}{}^{\un e}\{G^{\ov c}{}_{\un c}{}^{\un d\un f}-G^{\ov c\un d}{}_{\un c}{}^{\un f}-\tilde G^{\ov c\un f}{}_{\un c}{}^{\un d}\}+F_{\un c\ov c\ov d}\{\tfrac{1}{4}F_{\un a}{}^{\un e\un f}G^{\ov c}{}_{\un b}{}^{\ov d\un d}+\tfrac{1}{4}F_{\un b}{}^{\un e\un f}G^{\ov c\un d\ov d}{}_{\un a}\}+G_{\ov c\un a}{}^{\un d\un e}\{-G^{\ov c}{}_{\un b\un c}{}^{\un f}+G^{\ov c}{}_{\un c\un b}{}^{\un f}\}+G_{\ov c\un b\un c}{}^{\un d}\{-\tfrac{1}{2}\tilde G^{\ov c}{}_{\un a}{}^{\un e\un f}+\tilde G^{\ov c\un f}{}_{\un a}{}^{\un e}\}+G_{\ov c\un c\un b}{}^{\un d}\{\tfrac{1}{2}\tilde G^{\ov c}{}_{\un a}{}^{\un e\un f}-\tilde G^{\ov c\un f}{}_{\un a}{}^{\un e}\}+G_{\ov c}{}^{\un e}{}_{\un a}{}^{\un d}\{-G^{\ov c}{}_{\un b\un c}{}^{\un f}+G^{\ov c}{}_{\un c\un b}{}^{\un f}\}+\tfrac{1}{4}F_{\un c}{}^{\un e\un f}F^{\un d}{}_{\ov c\ov d}G^{\ov c}{}_{\un b}{}^{\ov d}{}_{\un a}-\tfrac{1}{2}G_{\ov c\un a\un b}{}^{\un d}\tilde G^{\ov c}{}_{\un c}{}^{\un e\un f}+G_{\ov c\un a\un c}{}^{\un e}\tilde G^{\ov c\un f}{}_{\un b}{}^{\un d}\big)+F^{\un d\un e}{}_{\un f}\big(F_{\un g}{}^{\ov b}{}_{\ov c}\{-F_{\un a}{}^{\un f\un g}G^{\ov a}{}_{\un b}{}^{\ov c}{}_{\un c}-F_{\un b}{}^{\un f\un g}G^{\ov a}{}_{\un c}{}^{\ov c}{}_{\un a}+F_{\un c}{}^{\un f\un g}G^{\ov a}{}_{\un b}{}^{\ov c}{}_{\un a}\}+G^{\ov a}{}_{\un c\ov c\un a}\{G^{\ov b}{}_{\un b}{}^{\ov c\un f}%
-2G^{\ov b\un f\ov c}{}_{\un b}\}+G^{\ov b}{}_{\un a\ov c\un b}\{-G^{\ov a}{}_{\un c}{}^{\ov c\un f}+2G^{\ov a\un f\ov c}{}_{\un c}\}+G^{\ov b}{}_{\un a\ov c\un c}\{G^{\ov a}{}_{\un b}{}^{\ov c\un f}-2G^{\ov a\un f\ov c}{}_{\un b}\}+G^{\ov b}{}_{\un a\ov c}{}^{\un f}\{G^{\ov a}{}_{\un b}{}^{\ov c}{}_{\un c}-G^{\ov a}{}_{\un c}{}^{\ov c}{}_{\un b}\}-\tfrac{1}{2}G^{\ov a\ov b}{}_{\ov c\un c}G^{\ov c}{}_{\un a\un b}{}^{\un f}+\tfrac{1}{4}G^{\ov a}{}_{\un b}{}^{\ov b}{}_{\un a}G_{\un c}{}^{\un f}-\tfrac{1}{4}G^{\ov a}{}_{\un b}{}^{\ov b}{}_{\un c}G_{\un a}{}^{\un f}-G^{\ov a}{}_{\un b\ov c\un a}G^{\ov b}{}_{\un c}{}^{\ov c\un f}-\tfrac{1}{4}G^{\ov a}{}_{\un c}{}^{\ov b}{}_{\un a}G_{\un b}{}^{\un f}\big)+F^{\un d\ov a}{}_{\ov c}\big(G^{\ov c}{}_{\un c\ov d\un a}\{-2F_{\un b}{}^{\un e}{}_{\un f}F^{\un f\ov b\ov d}+2G^{\ov b}{}_{\un b}{}^{\ov d\un e}-2G^{\ov b\un e\ov d}{}_{\un b}\}+F_{\ov d\un c}{}^{\un e}\{-2F^{\ov d}{}_{\un b\un f}G^{\ov b}{}_{\un a}{}^{\ov c\un f}+2F_{\un b}{}^{\ov b}{}_{\ov e}G^{\ov c\ov e\ov d}{}_{\un a}\}+G^{\ov b}{}_{\un a\ov d}{}^{\un e}\{2G^{\ov c}{}_{\un b}{}^{\ov d}{}_{\un c}-2G^{\ov c}{}_{\un c}{}^{\ov d}{}_{\un b}\}+G^{\ov c\un e}{}_{\ov d\un a}\{G^{\ov b}{}_{\un b}{}^{\ov d}{}_{\un c}-G^{\ov b}{}_{\un c}{}^{\ov d}{}_{\un b}\}-2F_{\un c}{}^{\ov b}{}_{\ov d}F_{\ov e\un b}{}^{\un e}G^{\ov c\ov d\ov e}{}_{\un a}+2F_{\un c}{}^{\un e}{}_{\un f}F^{\un f\ov b}{}_{\ov d}G^{\ov c}{}_{\un b}{}^{\ov d}{}_{\un a}+\tfrac{1}{4}G^{\ov b}{}_{\un a}{}^{\ov c}{}_{\un b}G_{\un c}{}^{\un e}-G^{\ov b}{}_{\un a\ov d\un b}G^{\ov c}{}_{\un c}{}^{\ov d\un e}+G^{\ov b}{}_{\un a\ov d\un c}G^{\ov c}{}_{\un b}{}^{\ov d\un e}\big)+F_{\ov c\un c}{}^{\un e}\big(G^{\ov a}{}_{\un f}{}^{\ov b}{}_{\un a}\{G^{\ov c}{}_{\un b}{}^{\un d\un f}-2G^{\ov c\un d}{}_{\un b}{}^{\un f}+G^{\ov c\un f}{}_{\un b}{}^{\un d}\}%
+G^{\ov b}{}_{\ov d}{}^{\ov c}{}_{\un a}\{-2G^{\ov a}{}_{\un b}{}^{\ov d\un d}+2G^{\ov a\un d\ov d}{}_{\un b}\}-2F^{\ov c}{}_{\un b\un f}F^{\un d\ov b}{}_{\ov d}G^{\ov a\un f\ov d}{}_{\un a}-\tfrac{1}{4}G^{\ov a\ov b\ov c}{}_{\un a}G_{\un b}{}^{\un d}+G^{\ov a\ov b}{}_{\ov d\un b}G^{\ov c}{}_{\un a}{}^{\ov d\un d}-G^{\ov a\ov b}{}_{\ov d}{}^{\un d}G^{\ov c}{}_{\un a}{}^{\ov d}{}_{\un b}+2G^{\ov a}{}_{\ov d}{}^{\ov c}{}_{\un b}G^{\ov b}{}_{\un a}{}^{\ov d\un d}-2G^{\ov b}{}_{\ov d}{}^{\ov c}{}_{\un b}G^{\ov a\un d\ov d}{}_{\un a}-G^{\ov a}{}_{\un b}{}^{\ov b}{}_{\un f}G^{\ov c\un d}{}_{\un a}{}^{\un f}\big)+G^{\ov a}{}_{\un b\ov c\un a}\big(F_{\un c}{}^{\un d}{}_{\un f}\{-F^{\un e\un f}{}_{\un g}F^{\un g\ov b\ov c}+G^{\ov b\un e\ov c\un f}-G^{\ov b\un f\ov c\un e}\}+F^{\un d\ov c}{}_{\ov d}\{G^{\ov b}{}_{\un c}{}^{\ov d\un e}-G^{\ov b\un e\ov d}{}_{\un c}\}-\tfrac{1}{2}F_{\un c}{}^{\ov b\ov c}G^{\un d\un e}+F_{\un c}{}^{\ov c}{}_{\ov d}G^{\ov b\un e\ov d\un d}-F_{\un c}{}^{\un e}{}_{\un f}G^{\ov b\un d\ov c\un f}+\tfrac{1}{4}F^{\un d\ov b\ov c}G_{\un c}{}^{\un e}+F^{\un e\ov c}{}_{\ov d}G^{\ov b\un d\ov d}{}_{\un c}\big)+F_{\ov c\un c\un f}\big(G^{\ov a}{}_{\un b}{}^{\ov b\un f}\{\tilde G^{\ov c}{}_{\un a}{}^{\un d\un e}+\tilde G^{\ov c\un d}{}_{\un a}{}^{\un e}-\tilde G^{\ov c\un e}{}_{\un a}{}^{\un d}\}+G^{\ov a\un f\ov b}{}_{\un a}\{\tilde G^{\ov c}{}_{\un b}{}^{\un d\un e}+\tilde G^{\ov c\un d}{}_{\un b}{}^{\un e}-\tilde G^{\ov c\un e}{}_{\un b}{}^{\un d}\}+G^{\ov a\un f\ov b\un e}\{2G^{\ov c}{}_{\un a\un b}{}^{\un d}-2G^{\ov c}{}_{\un b\un a}{}^{\un d}\}-G^{\ov a\un f\ov b}{}_{\un b}G^{\ov c\un e}{}_{\un a}{}^{\un d}\big)+G^{\ov a\un d}{}_{\ov c\un a}\big(F^{\un e\ov c}{}_{\ov d}\{-G^{\ov b}{}_{\un b}{}^{\ov d}{}_{\un c}+G^{\ov b}{}_{\un c}{}^{\ov d}{}_{\un b}\}+\tfrac{1}{4}F_{\un b}{}^{\ov b\ov c}G_{\un c}{}^{\un e}%
+2F_{\un b}{}^{\ov c}{}_{\ov d}G^{\ov b}{}_{\un c}{}^{\ov d\un e}+2F_{\un b}{}^{\un e}{}_{\un f}G^{\ov b\un f\ov c}{}_{\un c}-\tfrac{1}{4}F_{\un c}{}^{\ov b\ov c}G_{\un b}{}^{\un e}-2F_{\un c}{}^{\ov c}{}_{\ov d}G^{\ov b}{}_{\un b}{}^{\ov d\un e}-2F_{\un c}{}^{\un e}{}_{\un f}G^{\ov b\un f\ov c}{}_{\un b}+2F_{\ov d\un b}{}^{\un e}G^{\ov b\ov c\ov d}{}_{\un c}\big)+F_{\un a}{}^{\un d\un e}\big(G^{\ov a}{}_{\un b\ov c\un f}\{-2G^{\ov b}{}_{\un c}{}^{\ov c\un f}+2G^{\ov b\un f\ov c}{}_{\un c}\}+G^{\ov a}{}_{\un f\ov c\un b}\{2G^{\ov b}{}_{\un c}{}^{\ov c\un f}+G^{\ov b\un f\ov c}{}_{\un c}\}+2G^{\ov a}{}_{\ov c\ov d\un b}G^{\ov b\ov c\ov d}{}_{\un c}+\tfrac{1}{2}G_{\ov c\ov d}{}^{\ov a}{}_{\un b}G^{\ov c\ov d\ov b}{}_{\un c}-\tfrac{1}{4}G^{\ov a}{}_{\un b}{}^{\ov b}{}_{\un f}G_{\un c}{}^{\un f}-\tfrac{1}{4}G^{\ov a}{}_{\un f}{}^{\ov b}{}_{\un c}G_{\un b}{}^{\un f}\big)+F_{\ov c\un b\un f}\big(G^{\ov a}{}_{\un c}{}^{\ov b\un f}\{-\tilde G^{\ov c}{}_{\un a}{}^{\un d\un e}-\tilde G^{\ov c\un d}{}_{\un a}{}^{\un e}+\tilde G^{\ov c\un e}{}_{\un a}{}^{\un d}\}+G^{\ov a\un f\ov b}{}_{\un a}\{-\tilde G^{\ov c}{}_{\un c}{}^{\un d\un e}-\tilde G^{\ov c\un d}{}_{\un c}{}^{\un e}+\tilde G^{\ov c\un e}{}_{\un c}{}^{\un d}\}+G^{\ov a\un f\ov b}{}_{\un c}G^{\ov c\un e}{}_{\un a}{}^{\un d}+2G^{\ov a\un f\ov b\un e}G^{\ov c}{}_{\un c\un a}{}^{\un d}\big)+F_{\un b}{}^{\un d\un e}\big(G^{\ov a}{}_{\un f\ov c\un a}\{-2G^{\ov b}{}_{\un c}{}^{\ov c\un f}-G^{\ov b\un f\ov c}{}_{\un c}\}+G^{\ov b}{}_{\un a\ov c\un f}\{-2G^{\ov a}{}_{\un c}{}^{\ov c\un f}+2G^{\ov a\un f\ov c}{}_{\un c}\}+2G^{\ov a}{}_{\ov c\ov d\un c}G^{\ov b\ov c\ov d}{}_{\un a}-\tfrac{1}{4}G^{\ov a}{}_{\un c}{}^{\ov b}{}_{\un f}G_{\un a}{}^{\un f}-\tfrac{1}{4}G^{\ov a}{}_{\un f}{}^{\ov b}{}_{\un a}G_{\un c}{}^{\un f}\big)+F_{\un c}{}^{\un d\un e}\big(G^{\ov a}{}_{\un f\ov c\un a}\{2G^{\ov b}{}_{\un b}{}^{\ov c\un f}%
+G^{\ov b\un f\ov c}{}_{\un b}\}+G^{\ov b}{}_{\un a\ov c\un f}\{2G^{\ov a}{}_{\un b}{}^{\ov c\un f}-2G^{\ov a\un f\ov c}{}_{\un b}\}-2G^{\ov a}{}_{\ov c\ov d\un b}G^{\ov b\ov c\ov d}{}_{\un a}+\tfrac{1}{4}G^{\ov a}{}_{\un b}{}^{\ov b}{}_{\un f}G_{\un a}{}^{\un f}+\tfrac{1}{4}G^{\ov a}{}_{\un f}{}^{\ov b}{}_{\un a}G_{\un b}{}^{\un f}\big)+G^{\ov a}{}_{\un c\ov c\un a}\big(F_{\un b}{}^{\un d}{}_{\un f}\{F^{\un e\un f}{}_{\un g}F^{\un g\ov b\ov c}-G^{\ov b\un e\ov c\un f}+G^{\ov b\un f\ov c\un e}\}+2F_{\un b}{}^{\ov c}{}_{\ov d}G^{\ov b\un d\ov d\un e}+F_{\un b}{}^{\un e}{}_{\un f}G^{\ov b\un d\ov c\un f}-F^{\un d\ov c}{}_{\ov d}G^{\ov b}{}_{\un b}{}^{\ov d\un e}-F^{\un e\ov c}{}_{\ov d}G^{\ov b\un d\ov d}{}_{\un b}\big)+F_{\un a}{}^{\un e}{}_{\un f}\big(F^{\un f\ov b}{}_{\ov c}\{2F_{\un b}{}^{\un d}{}_{\un g}G^{\ov a\un g\ov c}{}_{\un c}-2F_{\un c}{}^{\un d}{}_{\un g}G^{\ov a\un g\ov c}{}_{\un b}\}+\tfrac{1}{2}G^{\ov a}{}_{\un b}{}^{\ov b}{}_{\un c}G^{\un d\un f}+G^{\ov a}{}_{\un b\ov c\un c}G^{\ov b\un d\ov c\un f}-2G^{\ov a\un d}{}_{\ov c\un b}G^{\ov b\un f\ov c}{}_{\un c}+2G^{\ov a\un d}{}_{\ov c\un c}G^{\ov b\un f\ov c}{}_{\un b}\big)+F^{\un d\ov b}{}_{\ov c}\big(G^{\ov c}{}_{\un a\ov d\un b}\{-G^{\ov a}{}_{\un c}{}^{\ov d\un e}+2G^{\ov a\un e\ov d}{}_{\un c}\}+G^{\ov c}{}_{\un a\ov d\un c}\{G^{\ov a}{}_{\un b}{}^{\ov d\un e}-2G^{\ov a\un e\ov d}{}_{\un b}\}+G^{\ov c}{}_{\un a\ov d}{}^{\un e}\{G^{\ov a}{}_{\un b}{}^{\ov d}{}_{\un c}-G^{\ov a}{}_{\un c}{}^{\ov d}{}_{\un b}\}\big)+G_{\un a}{}^{\un d}\big(F_{\un c}{}^{\ov a}{}_{\ov c}\{-\tfrac{1}{4}G^{\ov b}{}_{\un b}{}^{\ov c\un e}+\tfrac{1}{4}G^{\ov b\un e\ov c}{}_{\un b}\}-\tfrac{1}{4}F_{\un b}{}^{\ov a}{}_{\ov c}G^{\ov b\un e\ov c}{}_{\un c}+\tfrac{1}{16}F_{\un c}{}^{\ov a\ov b}G_{\un b}{}^{\un e}-\tfrac{1}{4}F^{\un e\ov a}{}_{\ov c}G^{\ov b}{}_{\un b}{}^{\ov c}{}_{\un c}%
-\tfrac{1}{4}F_{\ov c\un b}{}^{\un e}G^{\ov a\ov b\ov c}{}_{\un c}\big)+F_{\un a}{}^{\un d}{}_{\un f}\big(G^{\ov a}{}_{\un b\ov c\un c}\{F^{\un e\un f}{}_{\un g}F^{\un g\ov b\ov c}-G^{\ov b\un e\ov c\un f}+G^{\ov b\un f\ov c\un e}\}-\tfrac{1}{2}G^{\ov a}{}_{\un b}{}^{\ov b}{}_{\un c}G^{\un e\un f}\big)+F_{\un c\ov c\ov d}\big(-\tfrac{1}{2}G^{\ov a\un d\ov b}{}_{\un a}G^{\ov c}{}_{\un b}{}^{\ov d\un e}-\tfrac{1}{2}G^{\ov a\un d\ov b}{}_{\un b}G^{\ov c\un e\ov d}{}_{\un a}+\tfrac{1}{2}G^{\ov a\un e\ov b}{}_{\un a}G^{\ov c}{}_{\un b}{}^{\ov d\un d}+\tfrac{1}{2}G^{\ov a\un e\ov b}{}_{\un b}G^{\ov c\un d\ov d}{}_{\un a}\big)+F_{\ov c\un b}{}^{\un e}\big(G^{\ov b}{}_{\ov d}{}^{\ov c}{}_{\un a}\{2G^{\ov a}{}_{\un c}{}^{\ov d\un d}-2G^{\ov a\un d\ov d}{}_{\un c}\}+\tfrac{1}{4}G^{\ov a\ov b\ov c}{}_{\un a}G_{\un c}{}^{\un d}+G^{\ov a}{}_{\un c}{}^{\ov b}{}_{\un f}G^{\ov c\un d}{}_{\un a}{}^{\un f}\big)+F_{\ov c}{}^{\un e}{}_{\un f}\big(G^{\ov a}{}_{\un b}{}^{\ov b}{}_{\un a}\{G^{\ov c}{}_{\un c}{}^{\un d\un f}+\tilde G^{\ov c\un d}{}_{\un c}{}^{\un f}\}-G^{\ov a}{}_{\un b}{}^{\ov b}{}_{\un c}\tilde G^{\ov c\un d}{}_{\un a}{}^{\un f}-G^{\ov a}{}_{\un c}{}^{\ov b}{}_{\un a}\tilde G^{\ov c\un d}{}_{\un b}{}^{\un f}\big)+G_{\ov c\un a\ov d\un b}\big(-F_{\un c}{}^{\ov a\ov b}G^{\ov c\un e\ov d\un d}-\tfrac{1}{2}F^{\un d\ov c\ov d}G^{\ov a\un e\ov b}{}_{\un c}-2F^{\un e\ov b\ov c}G^{\ov a\un d\ov d}{}_{\un c}+\tfrac{1}{2}F^{\un e\ov c\ov d}G^{\ov a\un d\ov b}{}_{\un c}\big)+F_{\un c}{}^{\ov b}{}_{\ov c}\big(G^{\ov a\ov c}{}_{\ov d\un a}\tilde G^{\ov d\un e}{}_{\un b}{}^{\un d}+G^{\ov a\un d}{}_{\ov d\un b}G^{\ov c}{}_{\un a}{}^{\ov d\un e}+\tfrac{1}{4}G^{\ov a\un e\ov c}{}_{\un a}G_{\un b}{}^{\un d}\big)+F^{\un e\ov a}{}_{\ov c}\big(G^{\ov b\ov c}{}_{\ov d\un c}\{-2G^{\ov d}{}_{\un a\un b}{}^{\un d}%
+2G^{\ov d}{}_{\un b\un a}{}^{\un d}\}-2G^{\ov b\ov c}{}_{\ov d\un b}G^{\ov d}{}_{\un c\un a}{}^{\un d}\big)+F_{\un b}{}^{\un e}{}_{\un f}\big(2F_{\un c}{}^{\un d}{}_{\un g}F^{\un f\ov b}{}_{\ov c}G^{\ov a\un g\ov c}{}_{\un a}+\tfrac{1}{2}G^{\ov a}{}_{\un c}{}^{\ov b}{}_{\un a}G^{\un d\un f}\big)+G^{\ov a}{}_{\un b}{}^{\ov b}{}_{\un a}\big(\tfrac{1}{2}F_{\un c}{}^{\un d}{}_{\un f}G^{\un e\un f}-\tfrac{1}{2}F_{\un c}{}^{\un e}{}_{\un f}G^{\un d\un f}\big)+G_{\ov c\un a\ov d\un c}\big(F_{\un b}{}^{\ov a\ov b}G^{\ov c\un e\ov d\un d}+2F^{\un e\ov b\ov c}G^{\ov a\un d\ov d}{}_{\un b}\big)-F_{\un b}{}^{\ov b}{}_{\ov c}G^{\ov a\ov c}{}_{\ov d\un a}\tilde G^{\ov d\un e}{}_{\un c}{}^{\un d}-\tfrac{1}{2}F_{\un b}{}^{\un d}{}_{\un f}G^{\ov a}{}_{\un c}{}^{\ov b}{}_{\un a}G^{\un e\un f}\big]$\allowbreak\ 
$+F_{\un d\ov a\ov b}\big[G^{\ov b}{}_{\un a\ov c\un e}\big(G^{\ov a}{}_{\un b\ov d}{}^{\un d}\{2G^{\ov c}{}_{\un c}{}^{\ov d\un e}-2G^{\ov c\un e\ov d}{}_{\un c}\}+G^{\ov c\un e}{}_{\ov d\un b}\{2G^{\ov a}{}_{\un c}{}^{\ov d\un d}-2G^{\ov a\un d\ov d}{}_{\un c}\}+G_{\un c}{}^{\un d}\{-\tfrac{1}{4}G^{\ov a}{}_{\un b}{}^{\ov c\un e}+\tfrac{1}{4}G^{\ov a\un e\ov c}{}_{\un b}\}+G^{\ov a\ov c}{}_{\ov d\un c}G^{\ov d\un d}{}_{\un b}{}^{\un e}-G^{\ov a\ov c}{}_{\ov d}{}^{\un d}G^{\ov d}{}_{\un c\un b}{}^{\un e}+\tfrac{1}{2}G^{\ov a}{}_{\un c}{}^{\ov c}{}_{\un b}G^{\un d\un e}+\tfrac{1}{4}G^{\ov a}{}_{\un c}{}^{\ov c\un d}G_{\un b}{}^{\un e}+\tfrac{1}{4}G^{\ov a}{}_{\un c}{}^{\ov c\un e}G_{\un b}{}^{\un d}\big)+G_{\un e\un f}\big(F_{\un a}{}^{\un e}{}_{\un g}\{-\tfrac{1}{2}F_{\un b}{}^{\un d\un f}G^{\ov a}{}_{\un c}{}^{\ov b\un g}+\tfrac{1}{2}F_{\un c}{}^{\un d\un f}G^{\ov a}{}_{\un b}{}^{\ov b\un g}\}+G^{\ov a\ov b}{}_{\ov c\un a}\{\tfrac{1}{4}F^{\ov c}{}_{\un b}{}^{\un f}F_{\un c}{}^{\un d\un e}-\tfrac{1}{4}F^{\ov c}{}_{\un c}{}^{\un f}F_{\un b}{}^{\un d\un e}\}+G^{\ov b}{}_{\un a\un b}{}^{\un e}\{-\tfrac{1}{2}G^{\ov a}{}_{\un c}{}^{\un d\un f}+\tfrac{1}{2}\tilde G^{\ov a\un f}{}_{\un c}{}^{\un d}\}+\tfrac{1}{2}F_{\un b}{}^{\un e}{}_{\un g}F_{\un c}{}^{\un d\un f}G^{\ov a\un g\ov b}{}_{\un a}+\tfrac{1}{2}G^{\ov a}{}_{\un b\un a}{}^{\un e}G^{\ov b\un d}{}_{\un c}{}^{\un f}-\tfrac{1}{2}G^{\ov a}{}_{\un c\un a}{}^{\un e}G^{\ov b\un d}{}_{\un b}{}^{\un f}-\tfrac{1}{2}G^{\ov a}{}_{\un c\un b}{}^{\un f}G^{\ov b}{}_{\un a}{}^{\un d\un e}-\tfrac{1}{2}G^{\ov b}{}_{\un a\un c}{}^{\un e}\tilde G^{\ov a\un f}{}_{\un b}{}^{\un d}\big)+G^{\ov a}{}_{\un b}{}^{\ov b}{}_{\un e}\big(G_{\ov c\un f\un a}{}^{\un e}\{G^{\ov c}{}_{\un c}{}^{\un d\un f}+G^{\ov c\un f}{}_{\un c}{}^{\un d}+\tilde G^{\ov c\un d}{}_{\un c}{}^{\un f}\}%
+G_{\ov c\un a}{}^{\un e}{}_{\un f}\{-G^{\ov c}{}_{\un c}{}^{\un d\un f}+G^{\ov c\un f}{}_{\un c}{}^{\un d}\}-F_{\un a}{}^{\un e}{}_{\un f}F^{\un d}{}_{\ov c\ov d}G^{\ov c}{}_{\un c}{}^{\ov d\un f}-F_{\un c}{}^{\un d}{}_{\un f}F^{\un f}{}_{\ov c\ov d}G^{\ov c\un e\ov d}{}_{\un a}-G_{\ov c\un f\un c}{}^{\un e}\tilde G^{\ov c\un d}{}_{\un a}{}^{\un f}-\tfrac{1}{16}G_{\un a}{}^{\un e}G_{\un c}{}^{\un d}\big)+G^{\ov a}{}_{\un e}{}^{\ov b}{}_{\un a}\big(G_{\ov c\un f\un b}{}^{\un e}\{G^{\ov c}{}_{\un c}{}^{\un d\un f}+G^{\ov c\un f}{}_{\un c}{}^{\un d}+\tilde G^{\ov c\un d}{}_{\un c}{}^{\un f}\}+G_{\ov c\un b}{}^{\un e}{}_{\un f}\{-G^{\ov c}{}_{\un c}{}^{\un d\un f}+G^{\ov c\un f}{}_{\un c}{}^{\un d}\}+\tfrac{1}{4}F_{\un c\ov c\ov d}F^{\un d\un e}{}_{\un f}G^{\ov c}{}_{\un b}{}^{\ov d\un f}-G_{\ov c\un b\ov d}{}^{\un e}G^{\ov c}{}_{\un c}{}^{\ov d\un d}-G_{\ov c\un f\un c}{}^{\un e}\tilde G^{\ov c\un d}{}_{\un b}{}^{\un f}-\tfrac{1}{16}G_{\un b}{}^{\un e}G_{\un c}{}^{\un d}\big)+G^{\ov b}{}_{\ov c\ov d\un a}\big(G^{\ov a}{}_{\ov e}{}^{\ov d}{}_{\un b}\{2G^{\ov c}{}_{\un c}{}^{\ov e\un d}+2G^{\ov c\un d\ov e}{}_{\un c}\}+G^{\ov a}{}_{\ov e}{}^{\ov d}{}_{\un c}\{-2G^{\ov c}{}_{\un b}{}^{\ov e\un d}-2G^{\ov c\un d\ov e}{}_{\un b}\}+G^{\ov a}{}_{\un e}{}^{\ov c}{}_{\un b}\{-\tilde G^{\ov d}{}_{\un c}{}^{\un d\un e}-\tilde G^{\ov d\un d}{}_{\un c}{}^{\un e}\}+G^{\ov a}{}_{\un e}{}^{\ov c}{}_{\un c}\{\tilde G^{\ov d}{}_{\un b}{}^{\un d\un e}+\tilde G^{\ov d\un d}{}_{\un b}{}^{\un e}\}\big)+G_{\ov c\un a\ov d\un e}\big(F^{\un d\ov c\ov d}\{F_{\un b}{}^{\un e}{}_{\un f}G^{\ov a}{}_{\un c}{}^{\ov b\un f}-\tfrac{1}{2}F_{\ov e\un b}{}^{\un e}G^{\ov a\ov b\ov e}{}_{\un c}\}+G^{\ov a\ov b\ov d}{}_{\un b}\{-\tfrac{1}{2}G^{\ov c}{}_{\un c}{}^{\un d\un e}+\tfrac{1}{2}G^{\ov c\un e}{}_{\un c}{}^{\un d}\}%
+G^{\ov b\un d\ov c}{}_{\un b}\{2G^{\ov a}{}_{\un c}{}^{\ov d\un e}-2G^{\ov a\un e\ov d}{}_{\un c}\}+\tfrac{1}{4}F_{\un c}{}^{\ov c\ov d}F^{\un d\un e}{}_{\un f}G^{\ov a\un f\ov b}{}_{\un b}-2G^{\ov a}{}_{\un b}{}^{\ov d\un e}G^{\ov b\un d\ov c}{}_{\un c}\big)+G^{\ov b}{}_{\un a\ov c}{}^{\un d}\big(G^{\ov a}{}_{\un e\ov d\un c}\{-2G^{\ov c}{}_{\un b}{}^{\ov d\un e}-G^{\ov c\un e\ov d}{}_{\un b}\}-2G^{\ov a}{}_{\ov d\ov e\un c}G^{\ov c\ov d\ov e}{}_{\un b}+\tfrac{1}{4}G^{\ov a}{}_{\un c}{}^{\ov c}{}_{\un e}G_{\un b}{}^{\un e}+2G^{\ov a}{}_{\un c\ov d\un e}G^{\ov c}{}_{\un b}{}^{\ov d\un e}+\tfrac{1}{4}G^{\ov a}{}_{\un e}{}^{\ov c}{}_{\un b}G_{\un c}{}^{\un e}+2G^{\ov a}{}_{\un e\ov d\un b}G^{\ov c}{}_{\un c}{}^{\ov d\un e}\big)+G_{\ov c\ov d\ov e\un c}\big(\tfrac{1}{2}G^{\ov a\ov b\ov e}{}_{\un a}G^{\ov c}{}_{\un b}{}^{\ov d\un d}+\tfrac{1}{2}G^{\ov a\ov b\ov e}{}_{\un b}G^{\ov c\un d\ov d}{}_{\un a}+2G^{\ov a\ov d\ov e}{}_{\un a}G^{\ov b\un d\ov c}{}_{\un b}+\tfrac{1}{2}G^{\ov c\ov d\ov b\un d}G^{\ov a}{}_{\un b}{}^{\ov e}{}_{\un a}+\tfrac{1}{4}G^{\ov c\ov d\ov e\un d}G^{\ov a}{}_{\un b}{}^{\ov b}{}_{\un a}\big)+G^{\un d}{}_{\un e}\big(G^{\ov a\ov b}{}_{\ov c\un c}\{\tfrac{1}{4}G^{\ov c}{}_{\un a\un b}{}^{\un e}-\tfrac{1}{4}G^{\ov c}{}_{\un b\un a}{}^{\un e}\}+\tfrac{1}{4}G^{\ov a\ov b}{}_{\ov c\un b}G^{\ov c}{}_{\un c\un a}{}^{\un e}-\tfrac{3}{32}G^{\ov a}{}_{\un b}{}^{\ov b}{}_{\un a}G_{\un c}{}^{\un e}+\tfrac{1}{2}G^{\ov a}{}_{\un c\ov c}{}^{\un e}G^{\ov b}{}_{\un a}{}^{\ov c}{}_{\un b}\big)+G^{\ov a}{}_{\un c}{}^{\ov b}{}_{\un e}\big(G_{\ov c\un f\un a}{}^{\un e}\{-G^{\ov c}{}_{\un b}{}^{\un d\un f}-G^{\ov c\un f}{}_{\un b}{}^{\un d}-\tilde G^{\ov c\un d}{}_{\un b}{}^{\un f}\}+G_{\ov c\un f\un b}{}^{\un e}\tilde G^{\ov c\un d}{}_{\un a}{}^{\un f}\big)+G^{\ov b}{}_{\un e\ov c\un b}\big(G^{\ov a\ov c}{}_{\ov d\un c}\{-G^{\ov d}{}_{\un a}{}^{\un d\un e}%
+2G^{\ov d\un d}{}_{\un a}{}^{\un e}\}-G^{\ov a\ov c}{}_{\ov d}{}^{\un d}G^{\ov d}{}_{\un c\un a}{}^{\un e}+\tfrac{1}{4}G^{\ov a}{}_{\un c}{}^{\ov c\un d}G_{\un a}{}^{\un e}\big)+G^{\ov b\un d}{}_{\ov c\un c}\big(-2G^{\ov a}{}_{\ov d\ov e\un a}G^{\ov c\ov d\ov e}{}_{\un b}-\tfrac{1}{4}G^{\ov a}{}_{\un b}{}^{\ov c}{}_{\un e}G_{\un a}{}^{\un e}-\tfrac{1}{4}G^{\ov a}{}_{\un e}{}^{\ov c}{}_{\un a}G_{\un b}{}^{\un e}\big)+G^{\ov a}{}_{\ov c\ov d}{}^{\un d}\big(G^{\ov b}{}_{\un c}{}^{\ov c}{}_{\un e}G^{\ov d}{}_{\un a\un b}{}^{\un e}+G^{\ov b}{}_{\un e}{}^{\ov c}{}_{\un c}G^{\ov d}{}_{\un b\un a}{}^{\un e}\big)+G_{\ov c\ov d}{}^{\ov b\un d}\big(G^{\ov c}{}_{\un b}{}^{\ov d}{}_{\un e}G^{\ov a}{}_{\un c\un a}{}^{\un e}-G^{\ov c}{}_{\un c}{}^{\ov d}{}_{\un e}G^{\ov a}{}_{\un b\un a}{}^{\un e}\big)+G_{\ov c\ov d\ov e\un a}\big(\tfrac{1}{2}G^{\ov a\ov b\ov e}{}_{\un b}G^{\ov c}{}_{\un c}{}^{\ov d\un d}-\tfrac{1}{2}G^{\ov a\ov b\ov e}{}_{\un c}G^{\ov c}{}_{\un b}{}^{\ov d\un d}\big)+G_{\ov c\un a\ov d\un b}\big(\tfrac{1}{4}F^{\un d}{}_{\un e\un f}F^{\un e\ov c\ov d}G^{\ov a\un f\ov b}{}_{\un c}+\tfrac{1}{2}G^{\ov a\ov b\ov d}{}_{\un e}G^{\ov c}{}_{\un c}{}^{\un d\un e}\big)-\tfrac{1}{2}G^{\ov a\ov b}{}_{\ov c\un a}G_{\ov d\ov e}{}^{\ov c}{}_{\un b}G^{\ov d}{}_{\un c}{}^{\ov e\un d}-2G^{\ov a}{}_{\ov c\ov d\un b}G^{\ov b}{}_{\un e}{}^{\ov c}{}_{\un c}G^{\ov d\un d}{}_{\un a}{}^{\un e}+G^{\ov a}{}_{\ov c\ov d\un e}G^{\ov b}{}_{\un a}{}^{\ov c}{}_{\un b}G^{\ov d\un e}{}_{\un c}{}^{\un d}\big]$\allowbreak\ 
$+G_{\un d\un e}\big[F_{\ov a}{}^{\un e}{}_{\un f}\big(G^{\ov a}{}_{\un c\ov b\un b}\{-\tfrac{1}{2}G^{\ov b}{}_{\un a}{}^{\un d\un f}-\tfrac{1}{2}G^{\ov b\un f}{}_{\un a}{}^{\un d}-\tfrac{1}{2}\tilde G^{\ov b\un d}{}_{\un a}{}^{\un f}\}+F_{\ov b\un a\un g}\{-\tfrac{1}{2}F^{\ov b}{}_{\un b}{}^{\un f}G^{\ov a}{}_{\un c}{}^{\un d\un g}+\tfrac{1}{2}F^{\ov b}{}_{\un c}{}^{\un f}G^{\ov a}{}_{\un b}{}^{\un d\un g}\}+G^{\ov a}{}_{\un a\ov b\un b}\{\tfrac{1}{2}G^{\ov b\un f}{}_{\un c}{}^{\un d}+\tfrac{1}{2}\tilde G^{\ov b\un d}{}_{\un c}{}^{\un f}\}+G^{\ov a}{}_{\un b\ov b\un c}\{\tfrac{1}{2}G^{\ov b}{}_{\un a}{}^{\un d\un f}+\tfrac{1}{2}G^{\ov b\un f}{}_{\un a}{}^{\un d}\}+G^{\ov a\un f}{}_{\ov b\un c}\{-\tfrac{1}{2}G^{\ov b}{}_{\un a\un b}{}^{\un d}+\tfrac{1}{2}G^{\ov b}{}_{\un b\un a}{}^{\un d}\}+G_{\ov b\un c\un a}{}^{\un d}\{\tfrac{1}{2}G^{\ov a}{}_{\un b}{}^{\ov b\un f}-\tfrac{1}{2}G^{\ov a\un f\ov b}{}_{\un b}\}+G_{\un c}{}^{\un f}\{-\tfrac{1}{8}G^{\ov a}{}_{\un a\un b}{}^{\un d}+\tfrac{1}{8}G^{\ov a}{}_{\un b\un a}{}^{\un d}\}-\tfrac{1}{2}F_{\ov b\un b\un g}F^{\ov b}{}_{\un c}{}^{\un f}G^{\ov a}{}_{\un a}{}^{\un d\un g}-\tfrac{1}{2}G^{\ov a}{}_{\un a\ov b\un c}\tilde G^{\ov b\un d}{}_{\un b}{}^{\un f}+\tfrac{1}{2}G^{\ov a}{}_{\un a\ov b}{}^{\un f}G^{\ov b}{}_{\un b\un c}{}^{\un d}-\tfrac{1}{2}G^{\ov a}{}_{\un c\ov b}{}^{\un f}G^{\ov b}{}_{\un b\un a}{}^{\un d}-\tfrac{1}{8}G^{\ov a}{}_{\un c\un a}{}^{\un d}G_{\un b}{}^{\un f}\big)+F_{\ov a\un c}{}^{\un e}\big(G^{\ov a}{}_{\un a\ov b\un f}\{\tfrac{1}{2}G^{\ov b}{}_{\un b}{}^{\un d\un f}+\tfrac{1}{2}G^{\ov b\un f}{}_{\un b}{}^{\un d}\}+G_{\ov b\un f\un a}{}^{\un d}\{-\tfrac{1}{2}G^{\ov a}{}_{\un b}{}^{\ov b\un f}+\tfrac{1}{2}G^{\ov a\un f\ov b}{}_{\un b}\}+G_{\un a\un f}\{\tfrac{1}{8}G^{\ov a}{}_{\un b}{}^{\un d\un f}+\tfrac{1}{8}G^{\ov a\un f}{}_{\un b}{}^{\un d}\}%
+G_{\un b\un f}\{-\tfrac{1}{8}G^{\ov a}{}_{\un a}{}^{\un d\un f}-\tfrac{1}{8}G^{\ov a\un f}{}_{\un a}{}^{\un d}\}+\tfrac{1}{2}G^{\ov a}{}_{\ov b\ov c}{}^{\un d}G^{\ov b}{}_{\un a}{}^{\ov c}{}_{\un b}\big)+F_{\ov a\un b}{}^{\un e}\big(G_{\ov b\un f\un a}{}^{\un d}\{\tfrac{1}{2}G^{\ov a}{}_{\un c}{}^{\ov b\un f}-\tfrac{1}{2}G^{\ov a\un f\ov b}{}_{\un c}\}+\tfrac{1}{4}F^{\ov a}{}_{\un c\un f}F_{\un a}{}^{\un d}{}_{\un g}G^{\un f\un g}-\tfrac{1}{2}G^{\ov a}{}_{\un a\ov b\un f}G^{\ov b\un f}{}_{\un c}{}^{\un d}-\tfrac{1}{8}G^{\ov a}{}_{\un c}{}^{\un d}{}_{\un f}G_{\un a}{}^{\un f}+\tfrac{1}{8}G^{\ov a}{}_{\un f\un a}{}^{\un d}G_{\un c}{}^{\un f}\big)+F_{\un c\ov a\ov b}\big(G^{\ov b}{}_{\un a\ov c}{}^{\un d}\{-\tfrac{1}{2}G^{\ov a}{}_{\un b}{}^{\ov c\un e}+\tfrac{1}{2}G^{\ov a\un e\ov c}{}_{\un b}\}-\tfrac{3}{32}G^{\ov a}{}_{\un b}{}^{\ov b\un d}G_{\un a}{}^{\un e}-\tfrac{3}{32}G^{\ov a\un d\ov b}{}_{\un a}G_{\un b}{}^{\un e}+\tfrac{1}{2}G^{\ov a}{}_{\un f\un b}{}^{\un e}G^{\ov b}{}_{\un a}{}^{\un d\un f}\big)+G_{\ov a\un f}{}^{\un e}{}_{\un g}\big(F_{\un a}{}^{\un f\un g}\{-\tfrac{1}{2}G^{\ov a}{}_{\un b\un c}{}^{\un d}+\tfrac{1}{2}G^{\ov a}{}_{\un c\un b}{}^{\un d}\}-\tfrac{1}{2}F_{\un b}{}^{\un f\un g}G^{\ov a}{}_{\un c\un a}{}^{\un d}+\tfrac{1}{2}F_{\un c}{}^{\un f\un g}G^{\ov a}{}_{\un b\un a}{}^{\un d}\big)+G_{\ov a\un f\un a}{}^{\un d}\big(-\tfrac{1}{2}F_{\un b}{}^{\un f}{}_{\un g}G^{\ov a\un g}{}_{\un c}{}^{\un e}+\tfrac{1}{2}F_{\un c}{}^{\un f}{}_{\un g}G^{\ov a\un g}{}_{\un b}{}^{\un e}\big)+\tfrac{1}{2}F_{\un b\ov a\ov b}G^{\ov a}{}_{\un c\ov c}{}^{\un e}G^{\ov b}{}_{\un a}{}^{\ov c\un d}\big]$\allowbreak\ 
$+G_{\ov a\ov b\ov c\un d}\big[F_{\ov d\un a}{}^{\un d}\big(F^{\ov c}{}_{\un e\un f}\{F^{\ov d}{}_{\un b}{}^{\un f}G^{\ov a}{}_{\un c}{}^{\ov b\un e}-F^{\ov d}{}_{\un c}{}^{\un f}G^{\ov a}{}_{\un b}{}^{\ov b\un e}\}+\tfrac{1}{2}G^{\ov a\ov b}{}_{\ov e\un b}G^{\ov c\ov e\ov d}{}_{\un c}-\tfrac{1}{2}G^{\ov a\ov b}{}_{\ov e\un c}G^{\ov c\ov e\ov d}{}_{\un b}+G^{\ov a}{}_{\ov e}{}^{\ov d}{}_{\un b}G^{\ov b\ov e\ov c}{}_{\un c}-G^{\ov a}{}_{\ov e}{}^{\ov d}{}_{\un c}G^{\ov b\ov e\ov c}{}_{\un b}\big)+F_{\ov d\un c}{}^{\un d}\big(F^{\ov c}{}_{\un e\un f}F^{\ov d}{}_{\un b}{}^{\un f}G^{\ov a\un e\ov b}{}_{\un a}+\tfrac{1}{2}G^{\ov a\ov b}{}_{\ov e\un a}G^{\ov c\ov e\ov d}{}_{\un b}-\tfrac{1}{2}G^{\ov a\ov b}{}_{\ov e\un b}G^{\ov c\ov e\ov d}{}_{\un a}-G^{\ov a}{}_{\ov e}{}^{\ov c}{}_{\un b}G^{\ov b\ov e\ov d}{}_{\un a}-G^{\ov a}{}_{\ov e}{}^{\ov d}{}_{\un b}G^{\ov b\ov e\ov c}{}_{\un a}\big)+F^{\ov c\un d}{}_{\un e}\big(G^{\ov a\un e}{}_{\ov d\un a}\{G^{\ov b}{}_{\un b}{}^{\ov d}{}_{\un c}-G^{\ov b}{}_{\un c}{}^{\ov d}{}_{\un b}\}-G^{\ov a}{}_{\un b\ov d\un a}G^{\ov b}{}_{\un c}{}^{\ov d\un e}-G^{\ov a}{}_{\un c\ov d\un b}G^{\ov b}{}_{\un a}{}^{\ov d\un e}\big)+F_{\un c\ov d\ov e}\big(\tfrac{1}{4}G^{\ov a\ov b\ov c}{}_{\un a}G^{\ov d}{}_{\un b}{}^{\ov e\un d}+\tfrac{1}{4}G^{\ov a\ov b\ov c}{}_{\un b}G^{\ov d\un d\ov e}{}_{\un a}+\tfrac{1}{2}G^{\ov a\ov b\ov d}{}_{\un b}G^{\ov c\un d\ov e}{}_{\un a}-G^{\ov b\ov d\ov c\un d}G^{\ov a}{}_{\un b}{}^{\ov e}{}_{\un a}\big)+F_{\ov d\un b}{}^{\un d}\big(-\tfrac{1}{2}G^{\ov a\ov b}{}_{\ov e\un a}G^{\ov c\ov e\ov d}{}_{\un c}+\tfrac{1}{2}G^{\ov a\ov b}{}_{\ov e\un c}G^{\ov c\ov e\ov d}{}_{\un a}+G^{\ov a}{}_{\ov e}{}^{\ov c}{}_{\un c}G^{\ov b\ov e\ov d}{}_{\un a}+G^{\ov a}{}_{\ov e}{}^{\ov d}{}_{\un c}G^{\ov b\ov e\ov c}{}_{\un a}\big)+G^{\ov a\ov b\ov c}{}_{\un e}\big(F_{\ov d\un c}{}^{\un e}\{-\tfrac{1}{2}G^{\ov d}{}_{\un a\un b}{}^{\un d}%
+\tfrac{1}{2}G^{\ov d}{}_{\un b\un a}{}^{\un d}\}-\tfrac{1}{2}F_{\ov d\un b}{}^{\un e}G^{\ov d}{}_{\un c\un a}{}^{\un d}\big)+F^{\ov c}{}_{\un b\un e}\big(\tfrac{1}{4}G^{\ov a}{}_{\un c}{}^{\ov b\un e}G_{\un a}{}^{\un d}+\tfrac{1}{4}G^{\ov a\un e\ov b}{}_{\un a}G_{\un c}{}^{\un d}\big)+F_{\un c}{}^{\ov b}{}_{\ov d}G^{\ov a}{}_{\un e}{}^{\ov d}{}_{\un a}\{-G^{\ov c}{}_{\un b}{}^{\un d\un e}+G^{\ov c\un d}{}_{\un b}{}^{\un e}\}-\tfrac{1}{4}F^{\ov c}{}_{\un c\un e}G^{\ov a}{}_{\un b}{}^{\ov b\un e}G_{\un a}{}^{\un d}-\tfrac{1}{2}F_{\un b\ov d\ov e}G^{\ov a\ov b\ov d}{}_{\un c}G^{\ov c\un d\ov e}{}_{\un a}+F_{\ov d}{}^{\un d}{}_{\un e}G^{\ov a}{}_{\un c}{}^{\ov b\un e}G^{\ov c}{}_{\un b}{}^{\ov d}{}_{\un a}\big]$\allowbreak\ 
$+F_{\ov a\un d\un e}\big[G_{\ov b\un a\ov c}{}^{\un d}\big(-F^{\ov a\un e}{}_{\un f}F_{\un c}{}^{\ov b}{}_{\ov d}G^{\ov c}{}_{\un b}{}^{\ov d\un f}+\tfrac{1}{4}G^{\ov b\ov c\ov a}{}_{\un c}G_{\un b}{}^{\un e}-G^{\ov b\ov c}{}_{\ov d\un b}G^{\ov a\un e\ov d}{}_{\un c}+G^{\ov b\ov c}{}_{\ov d\un c}G^{\ov a\un e\ov d}{}_{\un b}+G^{\ov b}{}_{\un b}{}^{\ov c}{}_{\un f}G^{\ov a\un e}{}_{\un c}{}^{\un f}-G^{\ov b}{}_{\un c}{}^{\ov c}{}_{\un f}G^{\ov a\un e}{}_{\un b}{}^{\un f}\big)+G_{\ov b\un c\ov c}{}^{\un d}\big(G^{\ov b\ov c}{}_{\ov d\un b}\{-G^{\ov a}{}_{\un a}{}^{\ov d\un e}+G^{\ov a\un e\ov d}{}_{\un a}\}+G^{\ov b}{}_{\un b}{}^{\ov c}{}_{\un f}\{G^{\ov a}{}_{\un a}{}^{\un e\un f}-G^{\ov a\un e}{}_{\un a}{}^{\un f}\}-\tfrac{1}{4}G^{\ov b\ov c\ov a}{}_{\un a}G_{\un b}{}^{\un e}\big)+G_{\ov b\un b\ov c}{}^{\un d}\big(\tfrac{1}{4}G^{\ov b\ov c\ov a}{}_{\un a}G_{\un c}{}^{\un e}-G^{\ov b\ov c}{}_{\ov d\un c}G^{\ov a\un e\ov d}{}_{\un a}+G^{\ov b}{}_{\un c}{}^{\ov c}{}_{\un f}G^{\ov a\un e}{}_{\un a}{}^{\un f}\big)\big]$
\end{flushleft}

\paragraph*{The square of the field strength ($5033$ terms).} $b^{-3}\,\big[\Xi_{\tilde\mu\un b\un c}\,\Xi^{\tilde\mu\un b\un c}\big]^{(8)}$ is the sum of the following terms.

\medskip\noindent\textit{Terms with 2 fluxes and 6 derivatives (2 terms).}\nopagebreak
\begin{flushleft}\scriptsize
$D_{\un d}D_{\ov a}D_{\ov b}F_{\un e\ov c\ov d}\big[D^{\un d}D^{\ov a}D^{\ov b}F^{\un e\ov c\ov d}-D^{\un e}D^{\ov a}D^{\ov b}F^{\un d\ov c\ov d}\big]$
\end{flushleft}

\medskip\noindent\textit{Terms with 3 fluxes and 5 derivatives (73 terms).}\nopagebreak
\begin{flushleft}\scriptsize
$D_{\un d}D_{\ov a}F_{\un e\ov b\ov c}\big[F_{\un f}{}^{\ov b}{}_{\ov d}\big(-2D^{\un d}D^{\ov a}D^{\un e}F^{\un f\ov c\ov d}+4D^{\un d}D^{\ov a}D^{\un f}F^{\un e\ov c\ov d}-2D^{\un d}D^{\un e}D^{\ov a}F^{\un f\ov c\ov d}+4D^{\un d}D^{\un f}D^{\ov a}F^{\un e\ov c\ov d}+2D^{\un e}D^{\ov a}D^{\un d}F^{\un f\ov c\ov d}-4D^{\un e}D^{\ov a}D^{\un f}F^{\un d\ov c\ov d}+2D^{\un e}D^{\un d}D^{\ov a}F^{\un f\ov c\ov d}-4D^{\un e}D^{\un f}D^{\ov a}F^{\un d\ov c\ov d}\big)+F_{\un f}{}^{\ov a}{}_{\ov d}\big(D^{\un d}D^{\un e}D^{\ov d}F^{\un f\ov b\ov c}-2D^{\un d}D^{\un f}D^{\ov d}F^{\un e\ov b\ov c}-D^{\un e}D^{\un d}D^{\ov d}F^{\un f\ov b\ov c}+2D^{\un e}D^{\un f}D^{\ov d}F^{\un d\ov b\ov c}\big)+F_{\ov d}{}^{\un e}{}_{\un f}\big(2D^{\un d}D^{\ov a}D^{\ov d}F^{\un f\ov b\ov c}+2D^{\un d}D^{\ov d}D^{\ov a}F^{\un f\ov b\ov c}-2D^{\un f}D^{\ov a}D^{\ov d}F^{\un d\ov b\ov c}-2D^{\un f}D^{\ov d}D^{\ov a}F^{\un d\ov b\ov c}\big)+D^{\ov a}F_{\un f}{}^{\ov b}{}_{\ov d}\big(-4D^{\un d}D^{\un e}F^{\un f\ov c\ov d}+8D^{\un d}D^{\un f}F^{\un e\ov c\ov d}+4D^{\un e}D^{\un d}F^{\un f\ov c\ov d}-8D^{\un e}D^{\un f}F^{\un d\ov c\ov d}\big)+D^{\un d}F_{\un f}{}^{\ov b}{}_{\ov d}\big(-2D^{\ov a}D^{\un e}F^{\un f\ov c\ov d}+4D^{\ov a}D^{\un f}F^{\un e\ov c\ov d}-10D^{\un e}D^{\ov a}F^{\un f\ov c\ov d}+8D^{\un f}D^{\ov a}F^{\un e\ov c\ov d}\big)+D_{\ov d}F_{\un f}{}^{\ov b\ov c}\big(-D^{\un d}D^{\un e}F^{\un f\ov a\ov d}+2D^{\un d}D^{\un f}F^{\un e\ov a\ov d}+D^{\un e}D^{\un d}F^{\un f\ov a\ov d}-2D^{\un e}D^{\un f}F^{\un d\ov a\ov d}\big)+D^{\un d}F_{\un f}{}^{\ov a}{}_{\ov d}\big(4D^{\un e}D^{\ov d}F^{\un f\ov b\ov c}-4D^{\un f}D^{\ov d}F^{\un e\ov b\ov c}\big)+D^{\un e}F_{\un f}{}^{\ov b}{}_{\ov d}\big(2D^{\ov a}D^{\un d}F^{\un f\ov c\ov d}-4D^{\ov a}D^{\un f}F^{\un d\ov c\ov d}\big)+D_{\ov d}F^{\un d\ov b}{}_{\ov e}\big(4D^{\ov a}D^{\ov d}F^{\un e\ov c\ov e}%
+4D^{\ov d}D^{\ov a}F^{\un e\ov c\ov e}\big)+D_{\ov d}F^{\un e\ov b}{}_{\ov e}\big(-4D^{\ov a}D^{\ov d}F^{\un d\ov c\ov e}-4D^{\ov d}D^{\ov a}F^{\un d\ov c\ov e}\big)+2D^{\ov b}F^{\un d}{}_{\ov d\ov e}D^{\ov a}D^{\ov c}F^{\un e\ov d\ov e}-2D^{\ov b}F^{\un e}{}_{\ov d\ov e}D^{\ov a}D^{\ov c}F^{\un d\ov d\ov e}-6D_{\un f}F^{\un d\ov a}{}_{\ov d}D^{\un e}D^{\ov d}F^{\un f\ov b\ov c}-16D_{\un f}F^{\un d\ov c}{}_{\ov d}D^{\un e}D^{\ov a}F^{\un f\ov b\ov d}+4D_{\un f}F^{\un e\ov a}{}_{\ov d}D^{\un d}D^{\ov d}F^{\un f\ov b\ov c}+14D_{\un f}F^{\un e\ov c}{}_{\ov d}D^{\un d}D^{\ov a}F^{\un f\ov b\ov d}-2D_{\ov d}F^{\un d\ov a}{}_{\ov e}D^{\ov d}D^{\ov e}F^{\un e\ov b\ov c}+2D_{\ov d}F^{\un e\ov a}{}_{\ov e}D^{\ov d}D^{\ov e}F^{\un d\ov b\ov c}\big]$\allowbreak\ 
$+D_{\un d}D_{\ov a}D_{\ov b}F_{\un e\ov c\ov d}\big[F_{\un f}{}^{\ov c\ov d}\big(-2D^{\un d}D^{\ov a}F^{\ov b\un e\un f}+2D^{\un e}D^{\ov a}F^{\ov b\un d\un f}\big)+D^{\ov a}F_{\un f}{}^{\ov c\ov d}\big(-2D^{\un d}F^{\ov b\un e\un f}+2D^{\un e}F^{\ov b\un d\un f}\big)+D^{\ov b}F_{\un f}{}^{\ov c\ov d}\big(-2D^{\un d}F^{\ov a\un e\un f}+2D^{\un e}F^{\ov a\un d\un f}\big)-2F^{\un d\ov a}{}_{\ov e}D^{\ov e}D^{\ov b}F^{\un e\ov c\ov d}-2F^{\un d\ov b}{}_{\ov e}D^{\ov a}D^{\ov e}F^{\un e\ov c\ov d}+4F^{\un d\ov c}{}_{\ov e}D^{\ov a}D^{\ov b}F^{\un e\ov d\ov e}+2F^{\un e\ov a}{}_{\ov e}D^{\ov e}D^{\ov b}F^{\un d\ov c\ov d}+2F^{\un e\ov b}{}_{\ov e}D^{\ov a}D^{\ov e}F^{\un d\ov c\ov d}-4F^{\un e\ov c}{}_{\ov e}D^{\ov a}D^{\ov b}F^{\un d\ov d\ov e}+2D^{\ov a}F^{\ov b\un d}{}_{\un f}D^{\un e}F^{\un f\ov c\ov d}-2D^{\ov a}F^{\ov b\un e}{}_{\un f}D^{\un d}F^{\un f\ov c\ov d}-2D^{\ov a}F^{\un d\ov b}{}_{\ov e}D^{\ov e}F^{\un e\ov c\ov d}+4D^{\ov a}F^{\un d\ov c}{}_{\ov e}D^{\ov b}F^{\un e\ov d\ov e}+2D^{\ov a}F^{\un e\ov b}{}_{\ov e}D^{\ov e}F^{\un d\ov c\ov d}-4D^{\ov a}F^{\un e\ov c}{}_{\ov e}D^{\ov b}F^{\un d\ov d\ov e}\big]$\allowbreak\ 
$+D_{\un d}F_{\un e\ov a\ov b}\big[D^{\ov a}F_{\un f\ov c\ov d}\big(-D^{\un d}D^{\un e}D^{\ov b}F^{\un f\ov c\ov d}+2D^{\un d}D^{\un f}D^{\ov b}F^{\un e\ov c\ov d}+D^{\un e}D^{\un d}D^{\ov b}F^{\un f\ov c\ov d}-2D^{\un e}D^{\un f}D^{\ov b}F^{\un d\ov c\ov d}\big)+D_{\ov c}F_{\un f}{}^{\ov a}{}_{\ov d}\big(-2D^{\un d}D^{\un e}D^{\ov c}F^{\un f\ov b\ov d}+4D^{\un d}D^{\un f}D^{\ov c}F^{\un e\ov b\ov d}+2D^{\un e}D^{\un d}D^{\ov c}F^{\un f\ov b\ov d}-4D^{\un e}D^{\un f}D^{\ov c}F^{\un d\ov b\ov d}\big)+2D^{\ov a}D_{\ov c}F^{\un d}{}_{\ov d\ov e}D^{\ov b}D^{\ov c}F^{\un e\ov d\ov e}+2D_{\ov c}D^{\ov a}F^{\un d}{}_{\ov d\ov e}D^{\ov c}D^{\ov b}F^{\un e\ov d\ov e}+4D_{\ov c}D_{\ov d}F^{\un d\ov a}{}_{\ov e}D^{\ov c}D^{\ov d}F^{\un e\ov b\ov e}\big]$
\end{flushleft}

\medskip\noindent\textit{Terms with 4 fluxes and 4 derivatives (734 terms).}\nopagebreak
\begin{flushleft}\scriptsize
$D_{\un d}F_{\un e\ov a\ov b}\big[F_{\un f\ov c\ov d}\big(D^{\un f}F_{\un g}{}^{\ov b\ov d}\{-2D^{\un d}D^{\un e}F^{\un g\ov a\ov c}+4D^{\un d}D^{\un g}F^{\un e\ov a\ov c}+2D^{\un e}D^{\un d}F^{\un g\ov a\ov c}-4D^{\un e}D^{\un g}F^{\un d\ov a\ov c}\}+D_{\un g}F^{\un f\ov b\ov d}\{D^{\un d}D^{\un e}F^{\un g\ov a\ov c}-2D^{\un d}D^{\un g}F^{\un e\ov a\ov c}-D^{\un e}D^{\un d}F^{\un g\ov a\ov c}+2D^{\un e}D^{\un g}F^{\un d\ov a\ov c}\}+D^{\ov a}F^{\un f\ov c}{}_{\ov e}\{-4D^{\un d}D^{\ov b}F^{\un e\ov d\ov e}+4D^{\un e}D^{\ov b}F^{\un d\ov d\ov e}\}+D^{\ov d}F^{\un f\ov b}{}_{\ov e}\{-4D^{\un d}D^{\ov c}F^{\un e\ov a\ov e}+4D^{\un e}D^{\ov c}F^{\un d\ov a\ov e}\}+D^{\un f}F^{\ov d\un e}{}_{\un g}\{-2D^{\un d}D^{\ov c}F^{\un g\ov a\ov b}+2D^{\un g}D^{\ov c}F^{\un d\ov a\ov b}\}+D_{\ov e}F^{\un f\ov a\ov d}\{6D^{\un d}D^{\ov e}F^{\un e\ov b\ov c}-6D^{\un e}D^{\ov e}F^{\un d\ov b\ov c}\}-2D^{\ov a}F_{\ov e}{}^{\un d\un f}D^{\ov b}D^{\ov e}F^{\un e\ov c\ov d}-2D^{\ov b}F_{\ov e}{}^{\un e\un f}D^{\ov a}D^{\ov e}F^{\un d\ov c\ov d}+2D^{\ov c}F_{\ov e}{}^{\un e\un f}D^{\ov d}D^{\ov e}F^{\un d\ov a\ov b}-2D_{\ov e}F^{\ov a\un d\un f}D^{\ov e}D^{\ov b}F^{\un e\ov c\ov d}-2D_{\ov e}F^{\ov b\un e\un f}D^{\ov e}D^{\ov a}F^{\un d\ov c\ov d}+2D_{\ov e}F^{\ov c\un e\un f}D^{\ov e}D^{\ov d}F^{\un d\ov a\ov b}\big)+D_{\ov c}F_{\un f}{}^{\ov a}{}_{\ov d}\big(F^{\ov c\un f}{}_{\un g}\{2D^{\un d}D^{\un e}F^{\un g\ov b\ov d}-2D^{\un e}D^{\un d}F^{\un g\ov b\ov d}\}+D^{\ov c}F^{\un d\ov b}{}_{\ov e}\{-10D^{\un e}F^{\un f\ov d\ov e}+8D^{\un f}F^{\un e\ov d\ov e}\}+D^{\ov c}F^{\un f\ov b}{}_{\ov e}\{2D^{\un d}F^{\un e\ov d\ov e}-2D^{\un e}F^{\un d\ov d\ov e}\}+D^{\ov c}F^{\un f\ov d}{}_{\ov e}\{-2D^{\un d}F^{\un e\ov b\ov e}+2D^{\un e}F^{\un d\ov b\ov e}\}+D^{\ov c}F_{\un g}{}^{\ov b\ov d}\{2D^{\un d}F^{\un e\un f\un g}%
-2D^{\un e}F^{\un d\un f\un g}\}+D^{\un f}F_{\un g}{}^{\ov b\ov d}\{-4D^{\un d}F^{\ov c\un e\un g}+4D^{\un e}F^{\ov c\un d\un g}\}+4F^{\ov c\un d}{}_{\un g}D^{\un e}D^{\un f}F^{\un g\ov b\ov d}-8F^{\un d\ov b}{}_{\ov e}D^{\un e}D^{\ov c}F^{\un f\ov d\ov e}+4D^{\ov c}F^{\un d\ov d}{}_{\ov e}D^{\un f}F^{\un e\ov b\ov e}+2D^{\ov c}F^{\un e\ov b}{}_{\ov e}D^{\un d}F^{\un f\ov d\ov e}-4D^{\ov c}F_{\ov e}{}^{\un e\un f}D^{\ov e}F^{\un d\ov b\ov d}-4D^{\un d}F_{\un g}{}^{\ov b\ov d}D^{\un f}F^{\ov c\un e\un g}+4D^{\un e}F_{\un g}{}^{\ov b\ov d}D^{\un f}F^{\ov c\un d\un g}\big)+D^{\ov a}F_{\un f\ov c\ov d}\big(F^{\un d\ov b}{}_{\ov e}\{2D^{\un e}D^{\ov e}F^{\un f\ov c\ov d}-4D^{\un f}D^{\ov e}F^{\un e\ov c\ov d}\}+D^{\ov b}F^{\un f\ov d}{}_{\ov e}\{-4D^{\un d}F^{\un e\ov c\ov e}+4D^{\un e}F^{\un d\ov c\ov e}\}+D^{\ov b}F_{\un g}{}^{\ov c\ov d}\{D^{\un d}F^{\un e\un f\un g}-D^{\un e}F^{\un d\un f\un g}\}+D^{\un f}F_{\un g}{}^{\ov c\ov d}\{-2D^{\un d}F^{\ov b\un e\un g}+2D^{\un e}F^{\ov b\un d\un g}\}+D_{\ov e}F^{\un f\ov c\ov d}\{D^{\un d}F^{\un e\ov b\ov e}-D^{\un e}F^{\un d\ov b\ov e}\}+2F^{\ov b\un d}{}_{\un g}D^{\un e}D^{\un f}F^{\un g\ov c\ov d}-2F^{\ov b\un e}{}_{\un g}D^{\un d}D^{\un f}F^{\un g\ov c\ov d}+6D^{\ov b}F^{\un d\ov d}{}_{\ov e}D^{\un e}F^{\un f\ov c\ov e}-2D^{\ov b}F^{\un e\ov d}{}_{\ov e}D^{\un d}F^{\un f\ov c\ov e}-2D^{\un d}F_{\un g}{}^{\ov c\ov d}D^{\un f}F^{\ov b\un e\un g}+2D^{\un e}F_{\un g}{}^{\ov c\ov d}D^{\un f}F^{\ov b\un d\un g}-D^{\un f}F^{\un e\ov b}{}_{\ov e}D^{\ov e}F^{\un d\ov c\ov d}\big)+D_{\ov c}F_{\ov d}{}^{\un e}{}_{\un f}\big(D^{\ov c}F_{\un g}{}^{\ov a\ov b}\{-2D^{\un d}F^{\ov d\un f\un g}+2D^{\un f}F^{\ov d\un d\un g}\}+D^{\ov d}F_{\un g}{}^{\ov a\ov b}\{-2D^{\un d}F^{\ov c\un f\un g}+2D^{\un f}F^{\ov c\un d\un g}\}+2F^{\ov c\un d}{}_{\un g}D^{\un f}D^{\ov d}F^{\un g\ov a\ov b}%
-2F^{\ov c\un f}{}_{\un g}D^{\un d}D^{\ov d}F^{\un g\ov a\ov b}+2F^{\ov d\un d}{}_{\un g}D^{\un f}D^{\ov c}F^{\un g\ov a\ov b}-2F^{\ov d\un f}{}_{\un g}D^{\un d}D^{\ov c}F^{\un g\ov a\ov b}+4F^{\un d\ov a}{}_{\ov e}D^{\ov c}D^{\ov d}F^{\un f\ov b\ov e}-2F^{\un d\ov c}{}_{\ov e}D^{\ov e}D^{\ov d}F^{\un f\ov a\ov b}-2F^{\un d\ov d}{}_{\ov e}D^{\ov c}D^{\ov e}F^{\un f\ov a\ov b}+D^{\ov c}F^{\ov d\un d}{}_{\un g}D^{\un f}F^{\un g\ov a\ov b}-D^{\ov c}F^{\ov d\un f}{}_{\un g}D^{\un d}F^{\un g\ov a\ov b}+4D^{\ov c}F^{\un d\ov a}{}_{\ov e}D^{\ov d}F^{\un f\ov b\ov e}-2D^{\ov c}F^{\un d\ov d}{}_{\ov e}D^{\ov e}F^{\un f\ov a\ov b}+2D^{\ov c}F^{\un f\ov d}{}_{\ov e}D^{\ov e}F^{\un d\ov a\ov b}\big)+D_{\ov c}F_{\un f\ov d\ov e}\big(D^{\ov c}F^{\un d\ov a\ov b}\{D^{\un e}F^{\un f\ov d\ov e}-\tfrac{1}{2}D^{\un f}F^{\un e\ov d\ov e}\}+D^{\ov c}F^{\un d\ov a\ov d}\{22D^{\un e}F^{\un f\ov b\ov e}-12D^{\un f}F^{\un e\ov b\ov e}\}+3D^{\ov a}F^{\un d\ov d\ov e}D^{\un f}F^{\un e\ov b\ov c}+6D^{\ov b}F^{\un d\ov d\ov e}D^{\un e}F^{\un f\ov a\ov c}-2D^{\ov b}F^{\un e\ov d\ov e}D^{\un d}F^{\un f\ov a\ov c}+\tfrac{1}{2}D^{\ov c}F^{\un d\ov d\ov e}D^{\un e}F^{\un f\ov a\ov b}-6D^{\ov c}F^{\un e\ov a\ov d}D^{\un d}F^{\un f\ov b\ov e}-\tfrac{1}{2}D^{\ov c}F^{\un e\ov d\ov e}D^{\un d}F^{\un f\ov a\ov b}\big)+D_{\un f}D^{\un e}F_{\un g}{}^{\ov b}{}_{\ov c}\big(-4G^{\un d\ov a\un f\ov c\un g}-4G^{\un d\ov a\un g\ov c\un f}+2G^{\un d\ov c\un g\ov a\un f}+6G^{\un f\ov a\un d\ov c\un g}-4G^{\un f\ov a\un g\ov c\un d}+8G^{\un f\ov c\un g\ov a\un d}+4G^{\un g\ov a\un d\ov c\un f}+4G^{\un g\ov a\un f\ov c\un d}-4G^{\un g\ov c\un d\ov a\un f}-8G^{\un g\ov c\un f\ov a\un d}\big)+D_{\un f}D_{\un g}F^{\un e\ov b}{}_{\ov c}\big(10G^{\un d\ov a\un f\ov c\un g}+2G^{\un d\ov a\un g\ov c\un f}-2G^{\un d\ov c\un f\ov a\un g}%
-14G^{\un f\ov a\un d\ov c\un g}+3G^{\un f\ov a\un g\ov c\un d}-5G^{\un f\ov c\un g\ov a\un d}-2G^{\un g\ov a\un d\ov c\un f}-3G^{\un g\ov a\un f\ov c\un d}+2G^{\un g\ov c\un d\ov a\un f}+5G^{\un g\ov c\un f\ov a\un d}\big)+D_{\un f}D_{\ov c}F^{\un d\ov a}{}_{\ov d}\big(2F^{\ov c\un f}{}_{\un g}D^{\un g}F^{\un e\ov b\ov d}+20G^{\ov c\ov b\un e\ov d\un f}-16G^{\ov c\ov b\un f\ov d\un e}+20G^{\ov c\ov d\un f\ov b\un e}+18\tilde G^{\ov b\ov d\un e\ov c\un f}-12\tilde G^{\ov b\ov d\un f\ov c\un e}-20G^{\un e\ov b\ov d\ov c\un f}-4G^{\un f\ov d\ov b\ov c\un e}+16G^{\un e\ov c\un f\ov d\ov b}-12G^{\un f\ov c\un e\ov d\ov b}\big)+D^{\un d}D_{\ov c}F_{\un f}{}^{\ov a}{}_{\ov d}\big(-2F^{\ov c\un f}{}_{\un g}D^{\un g}F^{\un e\ov b\ov d}-12G^{\ov c\ov b\un e\ov d\un f}+12G^{\ov c\ov b\un f\ov d\un e}-12G^{\ov c\ov d\un f\ov b\un e}-10\tilde G^{\ov b\ov d\un e\ov c\un f}+8\tilde G^{\ov b\ov d\un f\ov c\un e}+12G^{\un e\ov b\ov d\ov c\un f}+8G^{\un e\ov c\un f\ov b\ov d}+8G^{\un f\ov c\un e\ov d\ov b}\big)+D_{\un f}F_{\un g\ov c\ov d}\big(D^{\un d}F^{\un f\ov a\ov c}\{12D^{\un e}F^{\un g\ov b\ov d}-26D^{\un g}F^{\un e\ov b\ov d}\}+D^{\un d}F^{\un g\ov a\ov b}\{-D^{\un e}F^{\un f\ov c\ov d}+\tfrac{1}{4}D^{\un f}F^{\un e\ov c\ov d}\}+\tfrac{1}{2}D^{\un d}F^{\un f\ov a\ov b}D^{\un e}F^{\un g\ov c\ov d}+4D^{\un d}F^{\un g\ov a\ov c}D^{\un f}F^{\un e\ov b\ov d}+12D^{\un e}F^{\un f\ov a\ov c}D^{\un g}F^{\un d\ov b\ov d}+\tfrac{1}{2}D^{\un e}F^{\un f\ov c\ov d}D^{\un g}F^{\un d\ov a\ov b}\big)+D_{\ov c}D^{\un e}F_{\un f}{}^{\ov b}{}_{\ov d}\big(4G^{\ov c\ov d\un d\ov a\un f}-4G^{\ov c\ov d\un f\ov a\un d}-4\tilde G^{\ov a\ov d\un d\ov c\un f}+4\tilde G^{\ov a\ov d\un f\ov c\un d}+4G^{\un d\ov a\ov d\ov c\un f}-4G^{\un f\ov a\ov d\ov c\un d}+4G^{\un d\ov c\un f\ov a\ov d}-4G^{\un f\ov c\un d\ov a\ov d}\big)%
+D_{\ov c}D_{\un f}F^{\un e\ov b}{}_{\ov d}\big(-2G^{\ov c\ov d\un d\ov a\un f}+2G^{\ov c\ov d\un f\ov a\un d}+2\tilde G^{\ov a\ov d\un d\ov c\un f}-2\tilde G^{\ov a\ov d\un f\ov c\un d}-2G^{\un d\ov a\ov d\ov c\un f}+2G^{\un f\ov a\ov d\ov c\un d}-2G^{\un d\ov c\un f\ov a\ov d}+2G^{\un f\ov c\un d\ov a\ov d}\big)+D^{\un d}D^{\ov a}F_{\un f\ov c\ov d}\big(8G^{\ov b\ov d\un e\ov c\un f}-8G^{\ov b\ov d\un f\ov c\un e}+4\tilde G^{\ov c\ov d\un f\ov b\un e}+4G^{\un e\ov c\ov d\ov b\un f}-4G^{\un f\ov c\ov d\ov b\un e}+4G^{\un e\ov b\un f\ov c\ov d}-4G^{\un f\ov b\un e\ov c\ov d}\big)+D^{\un e}D_{\ov c}F_{\un f}{}^{\ov a}{}_{\ov d}\big(-4F^{\un d\un f}{}_{\un g}D^{\ov c}F^{\un g\ov b\ov d}+16G^{\ov c\ov b\un d\ov d\un f}-8G^{\ov c\ov b\un f\ov d\un d}+16G^{\ov c\ov d\un f\ov b\un d}-16\tilde G^{\ov d\ov b\un d\ov c\un f}+8\tilde G^{\ov d\ov b\un f\ov c\un d}+12G^{\un f\ov b\ov d\ov c\un d}\big)+D_{\un f}D_{\un g}F^{\un d\ov a}{}_{\ov c}\big(-4G^{\un e\ov c\un f\ov b\un g}-16G^{\un f\ov b\un e\ov c\un g}+2G^{\un f\ov b\un g\ov c\un e}+4G^{\un f\ov c\un e\ov b\un g}-3G^{\un f\ov c\un g\ov b\un e}-2G^{\un g\ov b\un f\ov c\un e}+3G^{\un g\ov c\un f\ov b\un e}\big)+D^{\ov b}F_{\un f\ov c\ov d}\big(2F^{\un d\un f}{}_{\un g}D^{\un e}D^{\ov a}F^{\un g\ov c\ov d}-2F^{\un e\ov a}{}_{\ov e}D^{\un f}D^{\ov e}F^{\un d\ov c\ov d}-12D^{\ov a}F^{\un d\ov c}{}_{\ov e}D^{\un f}F^{\un e\ov d\ov e}+8D^{\ov a}F^{\un e\ov c}{}_{\ov e}D^{\un f}F^{\un d\ov d\ov e}+2D^{\un d}F^{\un f\ov a}{}_{\ov e}D^{\ov e}F^{\un e\ov c\ov d}-4D^{\un e}F^{\un f\ov a}{}_{\ov e}D^{\ov e}F^{\un d\ov c\ov d}\big)+D^{\un d}F_{\un f\ov c\ov d}\big(D^{\un f}F_{\un g}{}^{\ov a\ov b}\{-\tfrac{1}{2}D^{\un e}F^{\un g\ov c\ov d}+D^{\un g}F^{\un e\ov c\ov d}\}+D_{\un g}F^{\un e\ov a\ov c}\{18D^{\un f}F^{\un g\ov b\ov d}-4D^{\un g}F^{\un f\ov b\ov d}\}%
-8D^{\un e}F_{\un g}{}^{\ov b\ov d}D^{\un f}F^{\un g\ov a\ov c}-\tfrac{1}{4}D_{\un g}F^{\un e\ov c\ov d}D^{\un g}F^{\un f\ov a\ov b}\big)+D_{\un f}D_{\ov c}F^{\un e\ov b}{}_{\ov d}\big(18G^{\ov c\ov a\un d\ov d\un f}-6G^{\ov c\ov d\un d\ov a\un f}+18G^{\ov c\ov d\un f\ov a\un d}-18\tilde G^{\ov d\ov a\un d\ov c\un f}-10G^{\un d\ov a\ov d\ov c\un f}-10G^{\un d\ov c\un f\ov a\ov d}\big)+D^{\un e}D^{\ov a}F_{\un f\ov c\ov d}\big(-12G^{\ov b\ov d\un d\ov c\un f}+8G^{\ov b\ov d\un f\ov c\un d}-6\tilde G^{\ov c\ov d\un f\ov b\un d}+6G^{\un f\ov c\ov d\ov b\un d}+6G^{\un f\ov b\un d\ov c\ov d}\big)+D_{\un f}D^{\ov b}F^{\un e}{}_{\ov c\ov d}\big(-12G^{\ov a\ov d\un d\ov c\un f}+4G^{\ov a\ov d\un f\ov c\un d}-6\tilde G^{\ov c\ov d\un f\ov a\un d}-4G^{\un d\ov c\ov d\ov a\un f}-4G^{\un d\ov a\un f\ov c\ov d}\big)+F^{\un d}{}_{\ov c\ov d}\big(D_{\un f}F^{\ov d\un e}{}_{\un g}\{-2D^{\un f}D^{\ov c}F^{\un g\ov a\ov b}+2D^{\un g}D^{\ov c}F^{\un f\ov a\ov b}\}+D_{\ov e}F_{\un f}{}^{\ov a\ov b}\{-D^{\un e}D^{\ov e}F^{\un f\ov c\ov d}+D^{\un f}D^{\ov e}F^{\un e\ov c\ov d}\}\big)+D_{\ov c}F_{\un f}{}^{\ov b}{}_{\ov d}\big(-12F^{\un d\ov a}{}_{\ov e}D^{\un f}D^{\ov c}F^{\un e\ov d\ov e}+4F^{\un e\ov a}{}_{\ov e}D^{\un f}D^{\ov c}F^{\un d\ov d\ov e}+12D^{\ov c}F^{\un d\ov d}{}_{\ov e}D^{\un e}F^{\un f\ov a\ov e}-4D^{\ov c}F^{\un e\ov d}{}_{\ov e}D^{\un d}F^{\un f\ov a\ov e}\big)+D^{\un d}D_{\un f}F_{\un g}{}^{\ov a\ov b}\big(\tfrac{1}{2}G^{\un e\un f\un g}-G^{\un e\un g\un f}-\tfrac{1}{2}G^{\un f\un e\un g}+G^{\un g\un e\un f}\big)+D^{\un e}D_{\un f}F_{\un g}{}^{\ov a}{}_{\ov c}\big(-4G^{\un d\ov b\un f\ov c\un g}+8G^{\un d\ov b\un g\ov c\un f}+8G^{\un f\ov b\un d\ov c\un g}-16G^{\un g\ov b\un d\ov c\un f}\big)+D_{\un f}D^{\ov b}F^{\un d}{}_{\ov c\ov d}\big(6G^{\un e\ov c\ov d\ov a\un f}-4G^{\un f\ov c\ov d\ov a\un e}%
+6G^{\un e\ov a\un f\ov c\ov d}-4G^{\un f\ov a\un e\ov c\ov d}\big)+D_{\un f}D_{\ov c}F^{\un e\ov a}{}_{\ov d}\big(6G^{\ov c\ov b\un f\ov d\un d}-6\tilde G^{\ov d\ov b\un f\ov c\un d}+10G^{\un f\ov d\ov b\ov c\un d}+10G^{\un f\ov c\un d\ov d\ov b}\big)+D_{\un f}D_{\ov c}F_{\un g}{}^{\ov b}{}_{\ov d}\big(F^{\un d\ov a\ov d}\{-8D^{\un f}F^{\ov c\un e\un g}+8D^{\un g}F^{\ov c\un e\un f}\}+F^{\un e\ov a\ov d}\{2D^{\un f}F^{\ov c\un d\un g}-2D^{\un g}F^{\ov c\un d\un f}\}\big)+G_{\ov c\ov d}{}^{\ov a}{}_{\un f}\big(D^{\un d}D^{\un e}D^{\ov b}F^{\un f\ov c\ov d}-2D^{\un d}D^{\un f}D^{\ov b}F^{\un e\ov c\ov d}-D^{\un e}D^{\un d}D^{\ov b}F^{\un f\ov c\ov d}+2D^{\un e}D^{\un f}D^{\ov b}F^{\un d\ov c\ov d}\big)+G^{\ov a}{}_{\un f\un g}\big(D^{\un d}D^{\un e}F^{\ov b\un f\un g}-2D^{\un d}D^{\un f}F^{\ov b\un e\un g}-D^{\un e}D^{\un d}F^{\ov b\un f\un g}+2D^{\un e}D^{\un f}F^{\ov b\un d\un g}\big)+G_{\ov c\un f}{}^{\un e}{}_{\un g}\big(2D^{\un d}D^{\un f}D^{\ov c}F^{\un g\ov a\ov b}-D^{\un d}D^{\un g}D^{\ov c}F^{\un f\ov a\ov b}+D^{\un g}D^{\un d}D^{\ov c}F^{\un f\ov a\ov b}-2D^{\un g}D^{\un f}D^{\ov c}F^{\un d\ov a\ov b}\big)+G_{\un f}{}^{\un d}{}_{\un g}\big(\tfrac{1}{2}D^{\un e}D^{\un f}F^{\un g\ov a\ov b}-D^{\un e}D^{\un g}F^{\un f\ov a\ov b}-\tfrac{1}{2}D^{\un f}D^{\un e}F^{\un g\ov a\ov b}+D^{\un f}D^{\un g}F^{\un e\ov a\ov b}\big)+D^{\un e}F_{\un f\ov c\ov d}\big(-4D^{\un d}F_{\un g}{}^{\ov b\ov d}D^{\un g}F^{\un f\ov a\ov c}-\tfrac{1}{2}D^{\un f}F_{\un g}{}^{\ov a\ov b}D^{\un g}F^{\un d\ov c\ov d}-D_{\ov e}F^{\un d\ov c\ov d}D^{\ov e}F^{\un f\ov a\ov b}\big)+D^{\un e}D_{\ov c}F_{\un f}{}^{\ov b}{}_{\ov d}\big(8G^{\un d\ov a\ov d\ov c\un f}+8G^{\un d\ov c\un f\ov a\ov d}-12G^{\un f\ov c\un d\ov a\ov d}\big)+D_{\un f}D^{\ov a}F^{\un d}{}_{\ov c\ov d}\big(-12G^{\ov b\ov d\un e\ov c\un f}%
+8G^{\ov b\ov d\un f\ov c\un e}-6\tilde G^{\ov c\ov d\un f\ov b\un e}\big)+D_{\un f}D^{\un d}F_{\un g}{}^{\ov b}{}_{\ov c}\big(8G^{\un e\ov a\un f\ov c\un g}-2G^{\un f\ov c\un g\ov a\un e}+2G^{\un g\ov c\un f\ov a\un e}\big)+D_{\un f}F^{\un e}{}_{\ov c\ov d}\big(8D^{\un d}F_{\un g}{}^{\ov b\ov d}D^{\un g}F^{\un f\ov a\ov c}+\tfrac{1}{2}D_{\ov e}F^{\un d\ov c\ov d}D^{\ov e}F^{\un f\ov a\ov b}\big)+D^{\ov b}D_{\ov c}F^{\un e}{}_{\ov d\ov e}\big(-2G^{\ov a\ov d\ov e\ov c\un d}-2G^{\ov c\ov d\ov e\ov a\un d}\big)+D^{\un d}D_{\un f}F_{\un g}{}^{\ov a}{}_{\ov c}\big(6G^{\un e\ov b\un f\ov c\un g}-12G^{\un e\ov b\un g\ov c\un f}\big)+D^{\un d}D_{\un f}F_{\un g}{}^{\ov b}{}_{\ov c}\big(6G^{\un f\ov a\un e\ov c\un g}-12G^{\un g\ov a\un e\ov c\un f}\big)+D^{\un e}D^{\ov b}F_{\un f\ov c\ov d}\big(4G^{\un d\ov c\ov d\ov a\un f}+4G^{\un d\ov a\un f\ov c\ov d}\big)+D_{\un f}D^{\ov a}F^{\un e}{}_{\ov c\ov d}\big(-4G^{\un f\ov c\ov d\ov b\un d}-4G^{\un f\ov b\un d\ov c\ov d}\big)+D_{\un f}D^{\un d}F_{\un g}{}^{\ov a\ov b}\big(-\tfrac{1}{2}G^{\un e\un f\un g}+\tfrac{1}{2}G^{\un f\un e\un g}\big)+D_{\un f}D_{\un g}F^{\un d\ov a\ov b}\big(G^{\un e\un f\un g}-G^{\un f\un e\un g}\big)+D_{\ov c}D^{\ov b}F^{\un e}{}_{\ov d\ov e}\big(-2G^{\ov a\ov d\ov e\ov c\un d}-2G^{\ov c\ov d\ov e\ov a\un d}\big)+D_{\ov c}D^{\un e}F_{\un f}{}^{\ov a}{}_{\ov d}\big(6G^{\ov c\ov b\un d\ov d\un f}-4G^{\ov c\ov b\un f\ov d\un d}\big)+D_{\ov c}D_{\un f}F^{\un e\ov a}{}_{\ov d}\big(-6G^{\ov c\ov b\un d\ov d\un f}+2G^{\ov c\ov b\un f\ov d\un d}\big)+D_{\ov c}D_{\ov d}F^{\un e\ov b}{}_{\ov e}\big(-4G^{\ov c\ov a\ov e\ov d\un d}-4G^{\ov d\ov a\ov e\ov c\un d}\big)+G^{\ov a}{}_{\ov c\ov d}{}^{\ov b}{}_{\un f}\big(-D^{\un d}D^{\un e}F^{\un f\ov c\ov d}+D^{\un e}D^{\un d}F^{\un f\ov c\ov d}\big)+G_{\ov c\ov d\ov e}{}^{\ov b\un e}\big(-2D^{\ov a}D^{\ov c}F^{\un d\ov d\ov e}%
-2D^{\ov c}D^{\ov a}F^{\un d\ov d\ov e}\big)+G^{\ov a}{}_{\ov c}{}^{\un d}{}_{\ov d\un f}\big(-2D^{\ov b}D^{\un e}F^{\un f\ov c\ov d}+4D^{\ov b}D^{\un f}F^{\un e\ov c\ov d}\big)+G^{\ov b}{}_{\ov c}{}^{\un e}{}_{\ov d\un f}\big(-2D^{\ov a}D^{\un d}F^{\un f\ov c\ov d}+4D^{\ov a}D^{\un f}F^{\un d\ov c\ov d}\big)+G_{\ov c}{}^{\ov a\un e}{}_{\ov d\un f}\big(2D^{\ov c}D^{\un d}F^{\un f\ov b\ov d}-4D^{\ov c}D^{\un f}F^{\un d\ov b\ov d}\big)+G_{\ov c\ov d}{}^{\un e\ov a}{}_{\un f}\big(-12D^{\un d}D^{\ov c}F^{\un f\ov b\ov d}+16D^{\un f}D^{\ov c}F^{\un d\ov b\ov d}\big)+G_{\ov c\un f}{}^{\un d}\big(D^{\un e}D^{\ov c}F^{\un f\ov a\ov b}-D^{\un f}D^{\ov c}F^{\un e\ov a\ov b}\big)+G_{\ov c\un f}{}^{\un e}\big(-D^{\un d}D^{\ov c}F^{\un f\ov a\ov b}+D^{\un f}D^{\ov c}F^{\un d\ov a\ov b}\big)+12D^{\un e}F_{\un f}{}^{\ov b}{}_{\ov c}D^{\un f}F_{\un g}{}^{\ov a}{}_{\ov d}D^{\un g}F^{\un d\ov c\ov d}+6D_{\un f}D^{\un d}F_{\un g}{}^{\ov a}{}_{\ov c}G^{\un f\ov b\un e\ov c\un g}-20D_{\un f}D_{\un g}F^{\un d\ov b}{}_{\ov c}G^{\un e\ov a\un f\ov c\un g}-2D_{\un f}D_{\un g}F^{\un e\ov a}{}_{\ov c}G^{\un f\ov c\un d\ov b\un g}\big]$\allowbreak\ 
$+D_{\ov a}F_{\un d\ov b\ov c}\big[D_{\un e}D_{\ov d}F_{\un f}{}^{\ov b\ov c}\big(F^{\ov a\un f}{}_{\un g}\{4D^{\un e}F^{\ov d\un d\un g}-4D^{\un g}F^{\ov d\un d\un e}\}+4G^{\un e\ov d\ov a\un f\un d}-2G^{\un f\ov d\ov a\un e\un d}-2G^{\un d\ov a\un e\ov d\un f}+4G^{\un d\ov a\un f\ov d\un e}-4G^{\un d\ov d\un e\ov a\un f}+2G^{\un d\ov d\un f\ov a\un e}+4G^{\un e\ov a\un f\ov d\un d}+4G^{\un e\ov d\un d\ov a\un f}-2G^{\un e\ov d\un f\ov a\un d}-2G^{\un f\ov a\un d\ov d\un e}-4G^{\un f\ov a\un e\ov d\un d}-4G^{\un f\ov d\un d\ov a\un e}+2G^{\un f\ov d\un e\ov a\un d}\big)+D^{\ov c}F_{\un e\ov d\ov e}\big(D^{\ov a}F_{\un f}{}^{\ov d\ov e}\{2D^{\un d}F^{\ov b\un e\un f}-2D^{\un e}F^{\ov b\un d\un f}\}+D^{\ov b}F_{\un f}{}^{\ov d\ov e}\{2D^{\un d}F^{\ov a\un e\un f}-2D^{\un e}F^{\ov a\un d\un f}\}-2F^{\ov a\un d}{}_{\un f}D^{\un e}D^{\ov b}F^{\un f\ov d\ov e}-2F^{\ov b\un d}{}_{\un f}D^{\un e}D^{\ov a}F^{\un f\ov d\ov e}+2F^{\un d\ov a}{}_{\ov f}D^{\ov f}D^{\ov b}F^{\un e\ov d\ov e}+2F^{\un d\ov b}{}_{\ov f}D^{\ov a}D^{\ov f}F^{\un e\ov d\ov e}+4F^{\un e\ov d}{}_{\ov f}D^{\ov a}D^{\ov b}F^{\un d\ov e\ov f}+D^{\ov a}F^{\un d\ov b}{}_{\ov f}D^{\ov f}F^{\un e\ov d\ov e}-4D^{\ov a}F^{\un d\ov d}{}_{\ov f}D^{\ov b}F^{\un e\ov e\ov f}-2D^{\ov a}F^{\un e\ov b}{}_{\ov f}D^{\ov f}F^{\un d\ov d\ov e}+4D^{\ov a}F^{\un e\ov d}{}_{\ov f}D^{\ov b}F^{\un d\ov e\ov f}\big)+D_{\un e}F_{\ov d}{}^{\un d}{}_{\un f}\big(F^{\un e\ov d}{}_{\ov e}\{-2D^{\ov a}D^{\ov e}F^{\un f\ov b\ov c}-2D^{\ov e}D^{\ov a}F^{\un f\ov b\ov c}\}+F^{\un f\ov d}{}_{\ov e}\{2D^{\ov a}D^{\ov e}F^{\un e\ov b\ov c}+2D^{\ov e}D^{\ov a}F^{\un e\ov b\ov c}\}+D^{\ov a}F_{\un g}{}^{\ov b\ov c}\{-2D^{\un e}F^{\ov d\un f\un g}+2D^{\un f}F^{\ov d\un e\un g}\}+D^{\ov d}F_{\un g}{}^{\ov b\ov c}\{-2D^{\un e}F^{\ov a\un f\un g}+2D^{\un f}F^{\ov a\un e\un g}\}%
+4F^{\ov d\un e}{}_{\un g}D^{\un f}D^{\ov a}F^{\un g\ov b\ov c}-4F^{\ov d\un f}{}_{\un g}D^{\un e}D^{\ov a}F^{\un g\ov b\ov c}-8D^{\ov a}F^{\un e\ov c}{}_{\ov e}D^{\ov d}F^{\un f\ov b\ov e}+8D^{\ov a}F^{\un f\ov c}{}_{\ov e}D^{\ov d}F^{\un e\ov b\ov e}\big)+D_{\ov d}D_{\ov e}F_{\un e}{}^{\ov b\ov c}\big(2G^{\ov d\ov a\un d\ov e\un e}-4G^{\ov d\ov a\un e\ov e\un d}-4G^{\ov d\ov e\un d\ov a\un e}+2G^{\ov d\ov e\un e\ov a\un d}+2\tilde G^{\ov a\ov e\un d\ov d\un e}-4\tilde G^{\ov a\ov e\un e\ov d\un d}-2G^{\un d\ov a\ov e\ov d\un e}+2G^{\un e\ov d\ov a\ov e\un d}-2G^{\un d\ov d\un e\ov a\ov e}+4G^{\un e\ov d\un d\ov a\ov e}+2G^{\un e\ov e\un d\ov a\ov d}\big)+D_{\ov d}F_{\un e}{}^{\ov c}{}_{\ov e}\big(8F^{\ov d\un e}{}_{\un f}D^{\un d}D^{\ov a}F^{\un f\ov b\ov e}+4F^{\un d\ov a}{}_{\ov f}D^{\ov f}D^{\ov d}F^{\un e\ov b\ov e}-4F^{\un d\ov b}{}_{\ov f}D^{\ov a}D^{\ov d}F^{\un e\ov e\ov f}-4F^{\un e\ov d}{}_{\ov f}D^{\ov a}D^{\ov f}F^{\un d\ov b\ov e}-4F^{\un e\ov e}{}_{\ov f}D^{\ov a}D^{\ov d}F^{\un d\ov b\ov f}-2D^{\ov a}F^{\un d\ov b}{}_{\ov f}D^{\ov d}F^{\un e\ov e\ov f}+2D^{\ov a}F^{\un d\ov e}{}_{\ov f}D^{\ov d}F^{\un e\ov b\ov f}+4D^{\ov a}F^{\un e\ov b}{}_{\ov f}D^{\ov d}F^{\un d\ov e\ov f}-2D^{\ov a}F^{\un e\ov e}{}_{\ov f}D^{\ov d}F^{\un d\ov b\ov f}\big)+D_{\un e}D^{\ov a}F_{\un f}{}^{\ov b}{}_{\ov d}\big(-12G^{\un e\ov c\ov d\un f\un d}+8G^{\un f\ov c\ov d\un e\un d}+12G^{\un d\ov c\un f\ov d\un e}-8G^{\un d\ov d\un e\ov c\un f}+12G^{\un e\ov c\un f\ov d\un d}-6G^{\un e\ov d\un f\ov c\un d}-4G^{\un f\ov c\un d\ov d\un e}-12G^{\un f\ov c\un e\ov d\un d}+6G^{\un f\ov d\un e\ov c\un d}\big)+D_{\un e}D^{\un d}F_{\un f}{}^{\ov a}{}_{\ov d}\big(4G^{\ov d\ov c\un e\ov b\un f}-2G^{\ov d\ov c\un f\ov b\un e}-\tilde G^{\ov b\ov c\un e\ov d\un f}+2\tilde G^{\ov b\ov c\un f\ov d\un e}%
+2G^{\un e\ov b\ov c\ov d\un f}-2G^{\un f\ov b\ov c\ov d\un e}+2G^{\un e\ov d\un f\ov b\ov c}-2G^{\un f\ov d\un e\ov b\ov c}\big)+D_{\un e}D^{\un d}F_{\un f}{}^{\ov c}{}_{\ov d}\big(8G^{\ov a\ov d\un e\ov b\un f}-4G^{\ov a\ov d\un f\ov b\un e}-8\tilde G^{\ov b\ov d\un e\ov a\un f}+4\tilde G^{\ov b\ov d\un f\ov a\un e}+4G^{\un e\ov b\ov d\ov a\un f}-8G^{\un f\ov b\ov d\ov a\un e}+8G^{\un e\ov a\un f\ov b\ov d}-8G^{\un f\ov a\un e\ov b\ov d}\big)+D_{\ov d}D^{\ov a}F_{\un e}{}^{\ov c}{}_{\ov e}\big(8G^{\ov d\ov b\un e\ov e\un d}+8G^{\ov d\ov e\un d\ov b\un e}-4G^{\ov d\ov e\un e\ov b\un d}-4\tilde G^{\ov b\ov e\un d\ov d\un e}-8\tilde G^{\ov e\ov b\un e\ov d\un d}+4G^{\un d\ov b\ov e\ov d\un e}+4G^{\un d\ov d\un e\ov b\ov e}-8G^{\un e\ov d\un d\ov b\ov e}\big)+G^{\ov b}{}_{\un e\ov d\un f}\big(-2D^{\un d}D^{\ov a}D^{\un e}F^{\un f\ov c\ov d}+4D^{\un d}D^{\ov a}D^{\un f}F^{\un e\ov c\ov d}-2D^{\un d}D^{\un e}D^{\ov a}F^{\un f\ov c\ov d}+4D^{\un d}D^{\un f}D^{\ov a}F^{\un e\ov c\ov d}+2D^{\un e}D^{\ov a}D^{\un d}F^{\un f\ov c\ov d}-4D^{\un e}D^{\ov a}D^{\un f}F^{\un d\ov c\ov d}-2D^{\un e}D^{\un d}D^{\ov a}F^{\un f\ov c\ov d}-2D^{\un e}D^{\un f}D^{\ov a}F^{\un d\ov c\ov d}\big)+D_{\un e}D_{\un f}F^{\un d\ov a}{}_{\ov d}\big(-2G^{\ov d\ov c\un e\ov b\un f}-\tilde G^{\ov b\ov c\un e\ov d\un f}-\tilde G^{\ov b\ov c\un f\ov d\un e}-G^{\un e\ov b\ov c\ov d\un f}+G^{\un f\ov b\ov c\ov d\un e}-G^{\un e\ov d\un f\ov b\ov c}+G^{\un f\ov d\un e\ov b\ov c}\big)+D^{\ov a}D^{\ov c}F_{\un e\ov d\ov e}\big(4G^{\ov b\ov e\un d\ov d\un e}+2\tilde G^{\ov d\ov e\un e\ov b\un d}+2G^{\un d\ov d\ov e\ov b\un e}-2G^{\un e\ov d\ov e\ov b\un d}+2G^{\un d\ov b\un e\ov d\ov e}-2G^{\un e\ov b\un d\ov d\ov e}\big)+D_{\un e}D_{\un f}F^{\un d\ov c}{}_{\ov d}\big(-4G^{\ov a\ov d\un e\ov b\un f}+4\tilde G^{\ov b\ov d\un e\ov a\un f}%
-4G^{\un e\ov b\ov d\ov a\un f}+4G^{\un f\ov b\ov d\ov a\un e}-4G^{\un e\ov a\un f\ov b\ov d}+4G^{\un f\ov a\un e\ov b\ov d}\big)+G^{\ov a\ov c}{}_{\un e\ov d\un f}\big(4D^{\un d}D^{\un e}F^{\un f\ov b\ov d}-8D^{\un d}D^{\un f}F^{\un e\ov b\ov d}+4D^{\un e}D^{\un d}F^{\un f\ov b\ov d}+4D^{\un e}D^{\un f}F^{\un d\ov b\ov d}-8D^{\un f}D^{\un d}F^{\un e\ov b\ov d}+4D^{\un f}D^{\un e}F^{\un d\ov b\ov d}\big)+G^{\ov a}{}_{\un e\ov d\un f}\big(D^{\un d}D^{\un e}D^{\ov d}F^{\un f\ov b\ov c}-2D^{\un d}D^{\un f}D^{\ov d}F^{\un e\ov b\ov c}+D^{\un e}D^{\un d}D^{\ov d}F^{\un f\ov b\ov c}+D^{\un e}D^{\un f}D^{\ov d}F^{\un d\ov b\ov c}-2D^{\un f}D^{\un d}D^{\ov d}F^{\un e\ov b\ov c}+D^{\un f}D^{\un e}D^{\ov d}F^{\un d\ov b\ov c}\big)+D^{\ov a}D_{\ov d}F_{\un e}{}^{\ov c}{}_{\ov e}\big(-4G^{\ov d\ov e\un e\ov b\un d}-4\tilde G^{\ov b\ov e\un d\ov d\un e}+4G^{\un d\ov b\ov e\ov d\un e}+4G^{\un d\ov d\un e\ov b\ov e}-8G^{\un e\ov d\un d\ov b\ov e}\big)+D_{\un e}D^{\ov a}F_{\un f}{}^{\ov b\ov c}\big(\tfrac{1}{2}G^{\un d\un e\un f}-G^{\un e\un d\un f}-G^{\un e\un f\un d}+\tfrac{1}{2}G^{\un f\un d\un e}+G^{\un f\un e\un d}\big)+D_{\ov d}F_{\un e\ov e\ov f}\big(\tfrac{1}{4}D^{\ov a}F^{\un d\ov e\ov f}D^{\ov d}F^{\un e\ov b\ov c}+2D^{\ov a}F^{\un e\ov c\ov f}D^{\ov d}F^{\un d\ov b\ov e}+\tfrac{1}{4}D^{\ov a}F^{\un e\ov e\ov f}D^{\ov d}F^{\un d\ov b\ov c}-D^{\ov d}F^{\un d\ov a\ov e}D^{\ov f}F^{\un e\ov b\ov c}\big)+D^{\ov a}D_{\un e}F_{\un f}{}^{\ov b}{}_{\ov d}\big(-2G^{\un d\ov c\un e\ov d\un f}+4G^{\un d\ov c\un f\ov d\un e}+2G^{\un e\ov c\un d\ov d\un f}-4G^{\un f\ov c\un d\ov d\un e}\big)+G_{\ov d}{}^{\ov b\ov c}{}_{\ov e\un e}\big(-2D^{\un d}D^{\ov d}F^{\un e\ov a\ov e}-2D^{\un d}D^{\ov e}F^{\un e\ov a\ov d}+2D^{\un e}D^{\ov d}F^{\un d\ov a\ov e}+2D^{\un e}D^{\ov e}F^{\un d\ov a\ov d}\big)%
+G^{\ov a}{}_{\un e\un f}\big(\tfrac{1}{2}D^{\un d}D^{\un e}F^{\un f\ov b\ov c}-D^{\un d}D^{\un f}F^{\un e\ov b\ov c}-\tfrac{1}{2}D^{\un e}D^{\un d}F^{\un f\ov b\ov c}+D^{\un e}D^{\un f}F^{\un d\ov b\ov c}\big)+G_{\ov d\un e}{}^{\un d}{}_{\un f}\big(-2D^{\un e}D^{\ov a}D^{\ov d}F^{\un f\ov b\ov c}-2D^{\un e}D^{\ov d}D^{\ov a}F^{\un f\ov b\ov c}+2D^{\un f}D^{\ov a}D^{\ov d}F^{\un e\ov b\ov c}+2D^{\un f}D^{\ov d}D^{\ov a}F^{\un e\ov b\ov c}\big)+G_{\un e}{}^{\ov b}{}_{\un f}{}^{\ov c}{}_{\un g}\big(4D^{\un e}D^{\un d}F^{\ov a\un f\un g}-2D^{\un e}D^{\un f}F^{\ov a\un d\un g}-4D^{\un f}D^{\un d}F^{\ov a\un e\un g}+2D^{\un f}D^{\un e}F^{\ov a\un d\un g}\big)+D^{\ov a}D_{\ov d}F_{\un e}{}^{\ov b}{}_{\ov e}\big(4G^{\ov d\ov c\un d\ov e\un e}-8G^{\ov d\ov c\un e\ov e\un d}-8\tilde G^{\ov c\ov e\un e\ov d\un d}\big)+D_{\un e}D^{\ov b}F^{\un d}{}_{\ov d\ov e}\big(-2F_{\un f}{}^{\ov d\ov e}D^{\ov a}F^{\ov c\un e\un f}-2G^{\ov a\ov d\ov e\ov c\un e}-2G^{\ov c\ov d\ov e\ov a\un e}\big)+D^{\un d}D^{\ov b}F_{\un e\ov d\ov e}\big(2F_{\un f}{}^{\ov d\ov e}D^{\ov a}F^{\ov c\un e\un f}+2G^{\ov a\ov d\ov e\ov c\un e}\big)+D^{\un d}D_{\un e}F_{\un f}{}^{\ov a}{}_{\ov d}\big(-\tilde G^{\ov b\ov c\un e\ov d\un f}+2\tilde G^{\ov b\ov c\un f\ov d\un e}\big)+D_{\un e}D_{\ov d}F^{\un d\ov b}{}_{\ov e}\big(-8G^{\ov a\ov c\ov e\ov d\un e}-8G^{\ov d\ov c\ov e\ov a\un e}\big)+G^{\ov a}{}_{\ov d\ov e\un e}\big(2D^{\un d}D^{\ov e}D^{\ov d}F^{\un e\ov b\ov c}-2D^{\un e}D^{\ov e}D^{\ov d}F^{\un d\ov b\ov c}\big)+G^{\ov b}{}_{\ov d\ov e\un e}\big(-4D^{\un d}D^{\ov e}D^{\ov a}F^{\un e\ov c\ov d}+4D^{\un e}D^{\ov e}D^{\ov a}F^{\un d\ov c\ov d}\big)+G_{\ov d\ov e}{}^{\ov c}{}_{\un e}\big(2D^{\un d}D^{\ov a}D^{\ov b}F^{\un e\ov d\ov e}-2D^{\un e}D^{\ov a}D^{\ov b}F^{\un d\ov d\ov e}\big)+G_{\ov d}{}^{\ov b}{}_{\un e}{}^{\ov c}{}_{\un f}\big(-4D^{\un d}D^{\ov d}F^{\ov a\un e\un f}%
+4D^{\un e}D^{\ov d}F^{\ov a\un d\un f}\big)+G^{\ov c}{}_{\un e\ov d\un f}\big(-4D^{\un f}D^{\un d}D^{\ov a}F^{\un e\ov b\ov d}+2D^{\un f}D^{\un e}D^{\ov a}F^{\un d\ov b\ov d}\big)+G^{\ov c}{}_{\un e\un f}\big(2D^{\un d}D^{\ov a}F^{\ov b\un e\un f}-2D^{\un e}D^{\ov a}F^{\ov b\un d\un f}\big)-\tfrac{1}{2}D^{\ov a}F_{\un e\ov d\ov e}D_{\ov f}F^{\un d\ov d\ov e}D^{\ov f}F^{\un e\ov b\ov c}+8D^{\ov a}D^{\ov b}F_{\un e\ov d\ov e}G^{\ov c\ov e\un e\ov d\un d}-2D^{\un d}D^{\ov a}F_{\un e\ov d\ov e}G^{\ov c\ov d\ov e\ov b\un e}+8D^{\un d}D_{\ov d}F_{\un e}{}^{\ov b}{}_{\ov e}G^{\ov a\ov c\ov e\ov d\un e}+8D_{\un e}D^{\ov a}F_{\un f}{}^{\ov c}{}_{\ov d}G^{\un d\ov b\un e\ov d\un f}+4D_{\ov d}D^{\ov a}F_{\un e}{}^{\ov b}{}_{\ov e}G^{\ov d\ov c\un d\ov e\un e}\big]$\allowbreak\ 
$+F_{\un d\ov a\ov b}\big[F_{\un e\ov c\ov d}\big(D^{\un e}D_{\ov e}F_{\un f}{}^{\ov a\ov d}\{-4D^{\ov e}D^{\un d}F^{\un f\ov b\ov c}+2D^{\ov e}D^{\un f}F^{\un d\ov b\ov c}-4D^{\un d}D^{\ov e}F^{\un f\ov b\ov c}+2D^{\un f}D^{\ov e}F^{\un d\ov b\ov c}\}+D_{\un f}D^{\ov a}F_{\un g}{}^{\ov c\ov d}\{-2D^{\un f}D^{\un d}F^{\ov b\un e\un g}-D^{\un f}D^{\un g}F^{\ov b\un d\un e}+2D^{\un g}D^{\un d}F^{\ov b\un e\un f}+D^{\un g}D^{\un f}F^{\ov b\un d\un e}\}+D_{\un f}D^{\un d}F_{\un g}{}^{\ov b\ov d}\{-4D^{\un f}D^{\un e}F^{\un g\ov a\ov c}+4D^{\un f}D^{\un g}F^{\un e\ov a\ov c}+4D^{\un g}D^{\un e}F^{\un f\ov a\ov c}-4D^{\un g}D^{\un f}F^{\un e\ov a\ov c}\}+D_{\un f}D^{\un e}F_{\un g}{}^{\ov a\ov b}\{-\tfrac{1}{2}D^{\un f}D^{\un d}F^{\un g\ov c\ov d}+\tfrac{1}{2}D^{\un f}D^{\un g}F^{\un d\ov c\ov d}+\tfrac{1}{2}D^{\un g}D^{\un d}F^{\un f\ov c\ov d}-\tfrac{1}{2}D^{\un g}D^{\un f}F^{\un d\ov c\ov d}\}+D^{\un d}D^{\ov a}F_{\un f}{}^{\ov c}{}_{\ov e}\{4D^{\ov b}D^{\un e}F^{\un f\ov d\ov e}-2D^{\ov b}D^{\un f}F^{\un e\ov d\ov e}-4D^{\un f}D^{\ov b}F^{\un e\ov d\ov e}\}+D_{\un f}D_{\ov e}F^{\un e\ov a\ov d}\{4D^{\ov e}D^{\un d}F^{\un f\ov b\ov c}-2D^{\ov e}D^{\un f}F^{\un d\ov b\ov c}+2D^{\un f}D^{\ov e}F^{\un d\ov b\ov c}\}+D^{\ov b}F_{\ov e}{}^{\un e}{}_{\un f}\{-2D^{\un d}D^{\ov a}D^{\ov e}F^{\un f\ov c\ov d}+2D^{\un f}D^{\ov a}D^{\ov e}F^{\un d\ov c\ov d}\}+D_{\ov e}F^{\ov b\un e}{}_{\un f}\{-2D^{\un d}D^{\ov e}D^{\ov a}F^{\un f\ov c\ov d}+2D^{\un f}D^{\ov e}D^{\ov a}F^{\un d\ov c\ov d}\}+D^{\ov b}D_{\ov e}F_{\un f}{}^{\ov c\ov d}\{-2D^{\un d}D^{\ov a}F^{\ov e\un e\un f}-2D^{\un f}D^{\ov a}F^{\ov e\un d\un e}\}+D^{\un e}D^{\ov a}F_{\un f}{}^{\ov c}{}_{\ov e}\{8D^{\un d}D^{\ov b}F^{\un f\ov d\ov e}-4D^{\un f}D^{\ov b}F^{\un d\ov d\ov e}\}+D_{\un f}D^{\ov a}F^{\un d\ov c}{}_{\ov e}\{-4D^{\ov b}D^{\un e}F^{\un f\ov d\ov e}%
+2D^{\ov b}D^{\un f}F^{\un e\ov d\ov e}\}+D_{\un f}D_{\un g}F^{\un d\ov b\ov d}\{-D^{\un f}D^{\un g}F^{\un e\ov a\ov c}+D^{\un g}D^{\un f}F^{\un e\ov a\ov c}\}+D_{\un f}D_{\un g}F^{\un d\ov c\ov d}\{-\tfrac{1}{8}D^{\un f}D^{\un g}F^{\un e\ov a\ov b}+\tfrac{1}{8}D^{\un g}D^{\un f}F^{\un e\ov a\ov b}\}+D_{\ov e}D^{\ov b}F_{\un f}{}^{\ov c\ov d}\{-2D^{\un d}D^{\ov e}F^{\ov a\un e\un f}-2D^{\un f}D^{\ov e}F^{\ov a\un d\un e}\}-2D^{\ov a}D^{\ov d}F^{\un d}{}_{\ov e\ov f}D^{\ov b}D^{\ov c}F^{\un e\ov e\ov f}-4D^{\ov a}D_{\ov e}F^{\un d\ov d}{}_{\ov f}D^{\ov b}D^{\ov e}F^{\un e\ov c\ov f}-4D_{\ov e}D^{\ov a}F^{\un d\ov d}{}_{\ov f}D^{\ov e}D^{\ov b}F^{\un e\ov c\ov f}+2D_{\ov e}D_{\ov f}F^{\un d\ov a\ov c}D^{\ov e}D^{\ov f}F^{\un e\ov b\ov d}\big)+F_{\ov c\un e\un f}\big(D_{\un g}D_{\ov d}F^{\un e\ov a\ov b}\{-2D^{\un f}D^{\ov c}F^{\ov d\un d\un g}-2D^{\un f}D^{\ov d}F^{\ov c\un d\un g}+2D^{\un g}D^{\ov c}F^{\ov d\un d\un f}+2D^{\un g}D^{\ov d}F^{\ov c\un d\un f}\}+D^{\un d}D^{\ov a}F^{\un e}{}_{\ov d\ov e}\{-2D^{\ov b}D^{\ov c}F^{\un f\ov d\ov e}-2D^{\ov c}D^{\ov b}F^{\un f\ov d\ov e}\}+D^{\un d}D_{\ov d}F^{\un e\ov a}{}_{\ov e}\{-4D^{\ov c}D^{\ov d}F^{\un f\ov b\ov e}-4D^{\ov d}D^{\ov c}F^{\un f\ov b\ov e}\}+D^{\un f}D^{\ov c}F_{\un g}{}^{\ov a}{}_{\ov d}\{8D^{\un g}D^{\un d}F^{\un e\ov b\ov d}-2D^{\un g}D^{\un e}F^{\un d\ov b\ov d}\}+D_{\un g}D^{\ov c}F^{\un f\ov a}{}_{\ov d}\{-8D^{\un g}D^{\un d}F^{\un e\ov b\ov d}+2D^{\un g}D^{\un e}F^{\un d\ov b\ov d}\}\big)+F^{\un d}{}_{\ov c\ov d}\big(D_{\un e}D^{\ov a}F_{\un f}{}^{\ov c}{}_{\ov e}\{4D^{\un e}D^{\ov b}F^{\un f\ov d\ov e}-4D^{\un f}D^{\ov b}F^{\un e\ov d\ov e}\}+D_{\un e}D_{\ov e}F_{\un f}{}^{\ov a\ov b}\{-\tfrac{1}{2}D^{\un e}D^{\ov e}F^{\un f\ov c\ov d}+\tfrac{1}{2}D^{\un f}D^{\ov e}F^{\un e\ov c\ov d}\}+D_{\un e}D_{\ov e}F_{\un f}{}^{\ov a\ov d}\{-4D^{\un e}D^{\ov e}F^{\un f\ov b\ov c}%
+4D^{\un f}D^{\ov e}F^{\un e\ov b\ov c}\}+2D^{\ov a}D^{\ov d}F_{\un e\ov e\ov f}D^{\ov b}D^{\ov c}F^{\un e\ov e\ov f}+4D^{\ov a}D_{\ov e}F_{\un e}{}^{\ov d}{}_{\ov f}D^{\ov b}D^{\ov e}F^{\un e\ov c\ov f}+4D_{\ov e}D^{\ov a}F_{\un e}{}^{\ov d}{}_{\ov f}D^{\ov e}D^{\ov b}F^{\un e\ov c\ov f}-2D_{\ov e}D_{\ov f}F_{\un e}{}^{\ov a\ov c}D^{\ov e}D^{\ov f}F^{\un e\ov b\ov d}\big)+G_{\un e}{}^{\ov a}{}_{\ov c\ov d\un f}\big(4D^{\un e}D^{\ov d}D^{\un d}F^{\un f\ov b\ov c}-2D^{\un e}D^{\ov d}D^{\un f}F^{\un d\ov b\ov c}+4D^{\un e}D^{\un d}D^{\ov d}F^{\un f\ov b\ov c}-2D^{\un e}D^{\un f}D^{\ov d}F^{\un d\ov b\ov c}-4D^{\un f}D^{\ov d}D^{\un d}F^{\un e\ov b\ov c}+2D^{\un f}D^{\ov d}D^{\un e}F^{\un d\ov b\ov c}-4D^{\un f}D^{\un d}D^{\ov d}F^{\un e\ov b\ov c}+2D^{\un f}D^{\un e}D^{\ov d}F^{\un d\ov b\ov c}\big)+G_{\un e\ov c\un f}{}^{\ov a}{}_{\ov d}\big(4D^{\un e}D^{\ov c}D^{\un d}F^{\un f\ov b\ov d}-2D^{\un e}D^{\ov c}D^{\un f}F^{\un d\ov b\ov d}+4D^{\un e}D^{\un d}D^{\ov c}F^{\un f\ov b\ov d}-2D^{\un e}D^{\un f}D^{\ov c}F^{\un d\ov b\ov d}-4D^{\un f}D^{\ov c}D^{\un d}F^{\un e\ov b\ov d}+2D^{\un f}D^{\ov c}D^{\un e}F^{\un d\ov b\ov d}-4D^{\un f}D^{\un d}D^{\ov c}F^{\un e\ov b\ov d}+2D^{\un f}D^{\un e}D^{\ov c}F^{\un d\ov b\ov d}\big)+G_{\un e\ov c\un f}{}^{\ov a}{}_{\un g}\big(-2D^{\un e}D^{\un f}D^{\un d}F^{\un g\ov b\ov c}+D^{\un e}D^{\un f}D^{\un g}F^{\un d\ov b\ov c}+4D^{\un e}D^{\un g}D^{\un d}F^{\un f\ov b\ov c}-2D^{\un e}D^{\un g}D^{\un f}F^{\un d\ov b\ov c}+2D^{\un f}D^{\un e}D^{\un d}F^{\un g\ov b\ov c}-D^{\un f}D^{\un e}D^{\un g}F^{\un d\ov b\ov c}-4D^{\un f}D^{\un g}D^{\un d}F^{\un e\ov b\ov c}+2D^{\un f}D^{\un g}D^{\un e}F^{\un d\ov b\ov c}\big)+\tilde G^{\ov a}{}_{\ov c\un e\ov d\un f}\big(-4D^{\un e}D^{\ov d}D^{\un d}F^{\un f\ov b\ov c}+2D^{\un e}D^{\ov d}D^{\un f}F^{\un d\ov b\ov c}%
-2D^{\un e}D^{\un d}D^{\ov d}F^{\un f\ov b\ov c}+4D^{\un f}D^{\ov d}D^{\un d}F^{\un e\ov b\ov c}-2D^{\un f}D^{\ov d}D^{\un e}F^{\un d\ov b\ov c}+4D^{\un f}D^{\un d}D^{\ov d}F^{\un e\ov b\ov c}-2D^{\un f}D^{\un e}D^{\ov d}F^{\un d\ov b\ov c}\big)+D_{\un e}D^{\ov a}F_{\un f\ov c\ov d}\big(F^{\ov b\un d}{}_{\un g}\{-D^{\un e}D^{\un f}F^{\un g\ov c\ov d}+D^{\un f}D^{\un e}F^{\un g\ov c\ov d}\}+F^{\un d\ov b}{}_{\ov e}\{D^{\un e}D^{\ov e}F^{\un f\ov c\ov d}-D^{\un f}D^{\ov e}F^{\un e\ov c\ov d}\}-2F^{\un d\un e}{}_{\un g}D^{\un f}D^{\ov b}F^{\un g\ov c\ov d}+2F^{\un d\un f}{}_{\un g}D^{\un e}D^{\ov b}F^{\un g\ov c\ov d}\big)+G_{\ov c}{}^{\ov b}{}_{\un e\ov d\un f}\big(2D^{\un e}D^{\ov c}D^{\un d}F^{\un f\ov a\ov d}+2D^{\un e}D^{\un d}D^{\ov c}F^{\un f\ov a\ov d}-4D^{\un f}D^{\ov c}D^{\un d}F^{\un e\ov a\ov d}+2D^{\un f}D^{\ov c}D^{\un e}F^{\un d\ov a\ov d}-4D^{\un f}D^{\un d}D^{\ov c}F^{\un e\ov a\ov d}+2D^{\un f}D^{\un e}D^{\ov c}F^{\un d\ov a\ov d}\big)+G_{\un e}{}^{\ov b}{}_{\un f\ov c\un g}\big(-2D^{\un e}D^{\un d}D^{\un f}F^{\un g\ov a\ov c}+4D^{\un e}D^{\un d}D^{\un g}F^{\un f\ov a\ov c}-D^{\un e}D^{\un f}D^{\un g}F^{\un d\ov a\ov c}+2D^{\un f}D^{\un d}D^{\un e}F^{\un g\ov a\ov c}-4D^{\un f}D^{\un d}D^{\un g}F^{\un e\ov a\ov c}+D^{\un f}D^{\un e}D^{\un g}F^{\un d\ov a\ov c}\big)+D_{\un e}D_{\ov c}F_{\un f}{}^{\ov a}{}_{\ov d}\big(F^{\un d\ov b}{}_{\ov e}\{-4D^{\un e}D^{\ov c}F^{\un f\ov d\ov e}+4D^{\un f}D^{\ov c}F^{\un e\ov d\ov e}\}+F^{\un d\un f}{}_{\un g}\{8D^{\un e}D^{\ov c}F^{\un g\ov b\ov d}-8D^{\un g}D^{\ov c}F^{\un e\ov b\ov d}\}\big)+G_{\ov c}{}^{\ov b}{}_{\ov d\ov e\un e}\big(4D^{\un d}D^{\ov c}D^{\ov e}F^{\un e\ov a\ov d}+4D^{\un d}D^{\ov e}D^{\ov c}F^{\un e\ov a\ov d}-4D^{\un e}D^{\ov c}D^{\ov e}F^{\un d\ov a\ov d}-4D^{\un e}D^{\ov e}D^{\ov c}F^{\un d\ov a\ov d}\big)%
+G_{\un e}{}^{\ov a}{}_{\un f\ov c\ov d}\big(2D^{\un e}D^{\un d}D^{\ov b}F^{\un f\ov c\ov d}-D^{\un e}D^{\un f}D^{\ov b}F^{\un d\ov c\ov d}-2D^{\un f}D^{\un d}D^{\ov b}F^{\un e\ov c\ov d}+D^{\un f}D^{\un e}D^{\ov b}F^{\un d\ov c\ov d}\big)+F^{\un d\ov a}{}_{\ov c}\big(D^{\ov b}D_{\ov d}F_{\un e\ov e\ov f}D^{\ov c}D^{\ov d}F^{\un e\ov e\ov f}+D_{\ov d}D^{\ov b}F_{\un e\ov e\ov f}D^{\ov d}D^{\ov c}F^{\un e\ov e\ov f}+2D_{\ov d}D_{\ov e}F_{\un e}{}^{\ov b}{}_{\ov f}D^{\ov d}D^{\ov e}F^{\un e\ov c\ov f}\big)+\tilde G^{\ov b}{}_{\ov c\un e\ov d\un f}\big(2D^{\un d}D^{\un e}D^{\ov d}F^{\un f\ov a\ov c}-4D^{\un d}D^{\un f}D^{\ov d}F^{\un e\ov a\ov c}+2D^{\un e}D^{\un f}D^{\ov d}F^{\un d\ov a\ov c}\big)+F^{\ov a\un d}{}_{\un e}D_{\un f}D_{\ov c}F^{\un e}{}_{\ov d\ov e}\{-2D^{\ov b}D^{\ov c}F^{\un f\ov d\ov e}-2D^{\ov c}D^{\ov b}F^{\un f\ov d\ov e}\}+G^{\ov b}{}_{\ov c\ov d\ov e\un e}\big(2D^{\un d}D^{\ov e}D^{\ov a}F^{\un e\ov c\ov d}-2D^{\un e}D^{\ov e}D^{\ov a}F^{\un d\ov c\ov d}\big)\big]$\allowbreak\ 
$+D_{\un d}D_{\ov a}F_{\un e\ov b\ov c}\big[G^{\ov b}{}_{\un f}{}^{\ov c}{}_{\un g}\big(2D^{\un d}D^{\ov a}F^{\un e\un f\un g}+2D^{\un d}D^{\un e}F^{\ov a\un f\un g}-4D^{\un d}D^{\un f}F^{\ov a\un e\un g}-2D^{\un e}D^{\ov a}F^{\un d\un f\un g}-2D^{\un e}D^{\un d}F^{\ov a\un f\un g}+4D^{\un e}D^{\un f}F^{\ov a\un d\un g}\big)+F_{\ov d}{}^{\un e}{}_{\un f}\big(2F^{\ov a\un d}{}_{\un g}D^{\un f}D^{\ov d}F^{\un g\ov b\ov c}-2F^{\ov a\un f}{}_{\un g}D^{\un d}D^{\ov d}F^{\un g\ov b\ov c}+2F^{\ov d\un d}{}_{\un g}D^{\un f}D^{\ov a}F^{\un g\ov b\ov c}-2F^{\ov d\un f}{}_{\un g}D^{\un d}D^{\ov a}F^{\un g\ov b\ov c}\big)+G^{\ov b\ov c}{}_{\ov d\un f}\big(D^{\un d}D^{\un e}F^{\un f\ov a\ov d}-2D^{\un d}D^{\un f}F^{\un e\ov a\ov d}-D^{\un e}D^{\un d}F^{\un f\ov a\ov d}+2D^{\un e}D^{\un f}F^{\un d\ov a\ov d}\big)+G^{\ov b\un d}{}_{\ov d\un f}\big(-2D^{\ov a}D^{\un e}F^{\un f\ov c\ov d}+4D^{\ov a}D^{\un f}F^{\un e\ov c\ov d}+6D^{\un f}D^{\ov a}F^{\un e\ov c\ov d}\big)+D^{\un d}F^{\un e}{}_{\un f\un g}\big(8G^{\ov a\ov b\un f\ov c\un g}-2\tilde G^{\ov b\ov c\un g\ov a\un f}\big)+D^{\un e}F^{\un d}{}_{\un f\un g}\big(-8G^{\ov a\ov b\un f\ov c\un g}+2\tilde G^{\ov b\ov c\un g\ov a\un f}\big)+D^{\un d}D^{\ov a}F_{\un f}{}^{\ov b}{}_{\ov d}\big(-6G^{\ov c\un e\ov d\un f}+8G^{\ov c\un f\ov d\un e}\big)+D^{\un d}D_{\ov d}F_{\un f}{}^{\ov b\ov c}\big(-2G^{\ov a\un e\ov d\un f}+2G^{\ov a\un f\ov d\un e}\big)+D^{\un e}D^{\ov a}F_{\un f}{}^{\ov b}{}_{\ov d}\big(14G^{\ov c\un d\ov d\un f}-12G^{\ov c\un f\ov d\un d}\big)+D^{\un e}D_{\ov d}F_{\un f}{}^{\ov b\ov c}\big(6G^{\ov a\un d\ov d\un f}-4G^{\ov a\un f\ov d\un d}\big)+D_{\un f}D_{\ov d}F^{\un e\ov b\ov c}\big(-3G^{\ov a\un d\ov d\un f}+G^{\ov a\un f\ov d\un d}\big)+G^{\ov b}{}_{\ov d\ov e}{}^{\un d}\big(-4D^{\ov a}D^{\ov e}F^{\un e\ov c\ov d}%
-4D^{\ov e}D^{\ov a}F^{\un e\ov c\ov d}\big)+G^{\ov c}{}_{\ov d}{}^{\ov a}{}_{\un f}\big(4D^{\un d}D^{\un f}F^{\un e\ov b\ov d}-4D^{\un e}D^{\un f}F^{\un d\ov b\ov d}\big)+G_{\ov d}{}^{\ov b\un d\ov c}{}_{\un f}\big(-4D^{\ov a}F^{\ov d\un e\un f}-4D^{\ov d}F^{\ov a\un e\un f}\big)+G_{\ov d}{}^{\ov b\un e\ov c}{}_{\un f}\big(4D^{\ov a}F^{\ov d\un d\un f}+4D^{\ov d}F^{\ov a\un d\un f}\big)+G^{\ov b\un e}{}_{\ov d\un f}\big(2D^{\ov a}D^{\un d}F^{\un f\ov c\ov d}-4D^{\ov a}D^{\un f}F^{\un d\ov c\ov d}\big)+G_{\ov d}{}^{\un d\un e}{}_{\un f}\big(2D^{\ov a}D^{\ov d}F^{\un f\ov b\ov c}+2D^{\ov d}D^{\ov a}F^{\un f\ov b\ov c}\big)+2D^{\ov a}F^{\ov c\un d}{}_{\un f}G^{\ov b\un e\un f}-2D^{\ov a}F^{\ov c\un e}{}_{\un f}G^{\ov b\un d\un f}-4D^{\ov a}F^{\un d}{}_{\un f\un g}G^{\un e\ov b\un f\ov c\un g}+4D^{\ov a}F^{\un e}{}_{\un f\un g}G^{\un d\ov b\un f\ov c\un g}+4D_{\un f}F^{\ov a\un d}{}_{\un g}G^{\un e\ov c\un g\ov b\un f}-4D_{\un f}F^{\ov a\un e}{}_{\un g}G^{\un d\ov c\un g\ov b\un f}+2D^{\ov a}D^{\ov c}F^{\un d}{}_{\ov d\ov e}G^{\ov d\ov e\ov b\un e}-2D^{\ov a}D^{\ov c}F^{\un e}{}_{\ov d\ov e}G^{\ov d\ov e\ov b\un d}-\tfrac{1}{2}D^{\un d}D^{\ov a}F_{\un f}{}^{\ov b\ov c}G^{\un e\un f}+2D^{\un d}D_{\un f}F_{\un g}{}^{\ov b\ov c}G^{\ov a\un f\un e\un g}+\tfrac{1}{2}D^{\un e}D^{\ov a}F_{\un f}{}^{\ov b\ov c}G^{\un d\un f}-2D^{\un e}D_{\un f}F_{\un g}{}^{\ov b\ov c}G^{\ov a\un f\un d\un g}-2D_{\un f}D^{\ov a}F^{\un e\ov c}{}_{\ov d}G^{\ov b\un f\ov d\un d}+2D_{\ov d}D_{\ov e}F^{\un d\ov b\ov c}G^{\ov a\ov d\ov e\un e}+2D_{\ov d}D_{\ov e}F^{\un e\ov b\ov c}G^{\ov a\ov e\ov d\un d}\big]$\allowbreak\ 
$+G_{\ov a\un d\ov b\un e}\big[D_{\un f}D^{\un d}F_{\un g}{}^{\ov a}{}_{\ov c}\big(4D^{\un f}D^{\un e}F^{\un g\ov b\ov c}-4D^{\un f}D^{\un g}F^{\un e\ov b\ov c}-4D^{\un g}D^{\un e}F^{\un f\ov b\ov c}+4D^{\un g}D^{\un f}F^{\un e\ov b\ov c}\big)+D_{\ov c}F_{\ov d}{}^{\un e}{}_{\un f}\big(4D^{\un d}D^{\ov c}D^{\ov d}F^{\un f\ov a\ov b}-4D^{\un f}D^{\ov c}D^{\ov d}F^{\un d\ov a\ov b}\big)+D_{\un f}D_{\un g}F^{\un d\ov a}{}_{\ov c}\big(D^{\un f}D^{\un g}F^{\un e\ov b\ov c}-D^{\un g}D^{\un f}F^{\un e\ov b\ov c}\big)+D_{\ov c}D_{\ov d}F_{\un f}{}^{\ov a\ov b}\big(4D^{\un e}D^{\ov c}F^{\ov d\un d\un f}-4D^{\un f}D^{\ov c}F^{\ov d\un d\un e}\big)+D^{\ov a}D_{\ov c}F^{\un d}{}_{\ov d\ov e}D^{\ov b}D^{\ov c}F^{\un e\ov d\ov e}-2D^{\ov a}D_{\ov c}F^{\un e}{}_{\ov d\ov e}D^{\ov b}D^{\ov c}F^{\un d\ov d\ov e}+D_{\ov c}D^{\ov a}F^{\un d}{}_{\ov d\ov e}D^{\ov c}D^{\ov b}F^{\un e\ov d\ov e}-2D_{\ov c}D^{\ov a}F^{\un e}{}_{\ov d\ov e}D^{\ov c}D^{\ov b}F^{\un d\ov d\ov e}+2D_{\ov c}D_{\ov d}F^{\un d\ov a}{}_{\ov e}D^{\ov c}D^{\ov d}F^{\un e\ov b\ov e}-4D_{\ov c}D_{\ov d}F^{\un d\ov b}{}_{\ov e}D^{\ov c}D^{\ov d}F^{\un e\ov a\ov e}\big]$\allowbreak\ 
$+F_{\ov a\un d\un e}\big[G_{\un f\ov b\un g\ov c}{}^{\un d}\big(4D^{\un f}D^{\un e}D^{\ov a}F^{\un g\ov b\ov c}-2D^{\un f}D^{\un g}D^{\ov a}F^{\un e\ov b\ov c}-4D^{\un g}D^{\un e}D^{\ov a}F^{\un f\ov b\ov c}+2D^{\un g}D^{\un f}D^{\ov a}F^{\un e\ov b\ov c}\big)+D^{\un e}D^{\ov a}D_{\ov b}F_{\un f\ov c\ov d}\big(2G^{\un f\ov c\ov d\ov b\un d}+2G^{\un f\ov b\un d\ov c\ov d}\big)+D^{\un e}D_{\ov b}D^{\ov a}F_{\un f\ov c\ov d}\big(-4G^{\ov b\ov c\un f\ov d\un d}+2\tilde G^{\ov c\ov d\un d\ov b\un f}\big)+D_{\un f}D^{\ov a}D_{\ov b}F^{\un e}{}_{\ov c\ov d}\big(-2G^{\un f\ov c\ov d\ov b\un d}-2G^{\un f\ov b\un d\ov c\ov d}\big)+D_{\un f}D_{\ov b}D^{\ov a}F^{\un e}{}_{\ov c\ov d}\big(4G^{\ov b\ov c\un f\ov d\un d}-2\tilde G^{\ov c\ov d\un d\ov b\un f}\big)\big]$\allowbreak\ 
$+D_{\un d}F_{\ov a\un e\un f}\big[G_{\ov b}{}^{\un e}{}_{\un g}\big(-2D^{\un d}D^{\ov a}F^{\ov b\un f\un g}-2D^{\un d}D^{\ov b}F^{\ov a\un f\un g}+2D^{\un f}D^{\ov a}F^{\ov b\un d\un g}+2D^{\un f}D^{\ov b}F^{\ov a\un d\un g}\big)+D^{\ov a}D_{\ov b}F^{\un f}{}_{\ov c\ov d}\big(-4G^{\ov b\ov d\un e\ov c\un d}+2\tilde G^{\ov c\ov d\un e\ov b\un d}\big)+D_{\ov b}D^{\ov a}F^{\un f}{}_{\ov c\ov d}\big(-4G^{\ov b\ov d\un e\ov c\un d}+2\tilde G^{\ov c\ov d\un e\ov b\un d}\big)+G_{\ov b\ov c\ov d}{}^{\un e}\big(-2D^{\un d}D^{\ov a}D^{\ov d}F^{\un f\ov b\ov c}+2D^{\un f}D^{\ov a}D^{\ov d}F^{\un d\ov b\ov c}\big)\big]$\allowbreak\ 
$+G_{\un d\un e}\big[D_{\un f}D^{\un d}F_{\un g\ov a\ov b}\big(\tfrac{1}{2}D^{\un f}D^{\un e}F^{\un g\ov a\ov b}-\tfrac{1}{2}D^{\un f}D^{\un g}F^{\un e\ov a\ov b}-\tfrac{1}{2}D^{\un g}D^{\un e}F^{\un f\ov a\ov b}+\tfrac{1}{2}D^{\un g}D^{\un f}F^{\un e\ov a\ov b}\big)+D_{\un f}D_{\un g}F^{\un d}{}_{\ov a\ov b}\big(\tfrac{1}{8}D^{\un f}D^{\un g}F^{\un e\ov a\ov b}-\tfrac{1}{8}D^{\un g}D^{\un f}F^{\un e\ov a\ov b}\big)+D_{\un f}D_{\ov a}F_{\ov b}{}^{\un d}{}_{\un g}\big(D^{\un f}D^{\ov a}F^{\ov b\un e\un g}-D^{\un g}D^{\ov a}F^{\ov b\un e\un f}\big)\big]$\allowbreak\ 
$+D_{\ov a}F_{\ov b\un d\un e}\big[G_{\un f}{}^{\un d}{}_{\un g}\big(2D^{\un e}D^{\ov a}F^{\ov b\un f\un g}-2D^{\un f}D^{\ov a}F^{\ov b\un e\un g}\big)-4D^{\ov a}D^{\ov b}F_{\un f\ov c\ov d}G^{\un e\ov d\un f\ov c\un d}\big]$
\end{flushleft}

\medskip\noindent\textit{Terms with 5 fluxes and 3 derivatives (1623 terms).}\nopagebreak
\begin{flushleft}\scriptsize
$D_{\un d}F_{\un e\ov a\ov b}\big[F_{\un f\ov c\ov d}\big(D^{\ov a}F^{\un f\ov c}{}_{\ov e}\{-6G^{\ov b\ov e\un e\ov d\un d}-4\tilde G^{\ov d\ov e\un d\ov b\un e}+8\tilde G^{\ov d\ov e\un e\ov b\un d}+4G^{\un d\ov d\ov e\ov b\un e}-4G^{\un e\ov d\ov e\ov b\un d}+4G^{\un d\ov b\un e\ov d\ov e}-4G^{\un e\ov b\un d\ov d\ov e}\}+D^{\un f}F_{\un g}{}^{\ov b\ov d}\{-4G^{\un e\ov a\ov c\un d\un g}+8G^{\un d\ov a\un g\ov c\un e}-20G^{\un e\ov a\un g\ov c\un d}-12G^{\un e\ov c\un g\ov a\un d}\}+D_{\ov e}F^{\un f\ov a\ov d}\{10\tilde G^{\ov c\ov b\un d\ov e\un e}-6G^{\un e\ov c\ov b\ov e\un d}+6G^{\un d\ov e\un e\ov c\ov b}-6G^{\un e\ov e\un d\ov c\ov b}\}+G^{\ov c\ov d\ov a}{}_{\un g}\{D^{\un d}D^{\un e}F^{\ov b\un f\un g}+2D^{\un d}D^{\un g}F^{\ov b\un e\un f}-D^{\un e}D^{\un d}F^{\ov b\un f\un g}-2D^{\un e}D^{\un g}F^{\ov b\un d\un f}\}+D_{\un g}F^{\un f\ov b\ov c}\{-4G^{\un e\ov d\un g\ov a\un d}-2G^{\un g\ov d\un d\ov a\un e}+2G^{\un g\ov d\un e\ov a\un d}\}+D_{\un g}F^{\un f\ov b\ov d}\{2G^{\un e\ov a\ov c\un d\un g}-8G^{\un d\ov a\un g\ov c\un e}+24G^{\un e\ov a\un g\ov c\un d}\}+G^{\ov a\un d\ov c}{}_{\un g}\{16D^{\un e}D^{\un f}F^{\un g\ov b\ov d}-8D^{\un e}D^{\un g}F^{\un f\ov b\ov d}-13D^{\un g}D^{\un f}F^{\un e\ov b\ov d}\}+G^{\ov b}{}_{\un g}{}^{\ov c\un d}\{4D^{\un f}D^{\un e}F^{\un g\ov a\ov d}+6D^{\un g}D^{\un e}F^{\un f\ov a\ov d}-8D^{\un g}D^{\un f}F^{\un e\ov a\ov d}\}+G^{\ov c}{}_{\un g}{}^{\ov d\un e}\{3D^{\un d}D^{\un f}F^{\un g\ov a\ov b}+D^{\un g}D^{\un d}F^{\un f\ov a\ov b}-2D^{\un g}D^{\un f}F^{\un d\ov a\ov b}\}+D^{\ov b}F_{\ov e}{}^{\un e\un f}\{2G^{\ov a\ov c\ov d\ov e\un d}+2G^{\ov e\ov c\ov d\ov a\un d}\}+D^{\ov d}F^{\un f\ov b}{}_{\ov e}\{4G^{\un d\ov c\un e\ov a\ov e}-4G^{\un e\ov c\un d\ov a\ov e}\}+D^{\un f}F^{\ov d\un e}{}_{\un g}\{2G^{\un d\ov c\un g\ov a\ov b}%
-2G^{\un g\ov c\un d\ov a\ov b}\}+D_{\un g}F^{\un f\ov a\ov b}\{-4G^{\un e\ov d\un g\ov c\un d}+2G^{\un g\ov d\un e\ov c\un d}\}+D_{\ov e}F^{\ov b\un e\un f}\{2G^{\ov a\ov c\ov d\ov e\un d}+2G^{\ov e\ov c\ov d\ov a\un d}\}+D_{\ov e}F^{\un d\ov a\ov b}\{G^{\un e\ov c\ov d\ov e\un f}-4G^{\un f\ov e\ov c\ov d\un e}\}+D^{\un e}D^{\ov a}F_{\un g}{}^{\ov c\ov d}\{-6G^{\ov b\un d\un f\un g}-2\tilde G^{\ov b\un f\un d\un g}\}+D_{\un g}D^{\ov b}F^{\un e\ov c\ov d}\{-6G^{\ov a\un d\un f\un g}-2G^{\ov a\un g\un d\un f}\}+G^{\ov a\ov c\ov d}{}_{\ov e}{}^{\un f}\{2D^{\un d}F^{\un e\ov b\ov e}-2D^{\un e}F^{\un d\ov b\ov e}\}+G_{\ov e}{}^{\ov c\ov d\ov b\un e}\{2D^{\ov a}F^{\ov e\un d\un f}+2D^{\ov e}F^{\ov a\un d\un f}\}+G^{\ov c}{}_{\ov e}{}^{\ov a\un d}\{-2D^{\ov b}D^{\un e}F^{\un f\ov d\ov e}+4D^{\ov b}D^{\un f}F^{\un e\ov d\ov e}\}+G^{\ov c}{}_{\ov e}{}^{\ov a\un f}\{4D^{\un d}D^{\ov b}F^{\un e\ov d\ov e}-4D^{\un e}D^{\ov b}F^{\un d\ov d\ov e}\}+G^{\ov c}{}_{\ov e}{}^{\ov b\un e}\{-2D^{\ov a}D^{\un d}F^{\un f\ov d\ov e}+4D^{\ov a}D^{\un f}F^{\un d\ov d\ov e}\}+G^{\ov a\un e\ov c}{}_{\un g}\{-12D^{\un d}D^{\un f}F^{\un g\ov b\ov d}+6D^{\un d}D^{\un g}F^{\un f\ov b\ov d}\}+G^{\ov b\un e\ov d}{}_{\un g}\{-6D^{\un g}D^{\un d}F^{\un f\ov a\ov c}+17D^{\un g}D^{\un f}F^{\un d\ov a\ov c}\}+G^{\ov b\un e\un f}{}_{\un g}\{4D^{\un d}D^{\ov a}F^{\un g\ov c\ov d}-6D^{\un g}D^{\ov a}F^{\un d\ov c\ov d}\}+G^{\ov d\un f\un e}{}_{\un g}\{2D^{\un d}D^{\ov c}F^{\un g\ov a\ov b}-2D^{\un g}D^{\ov c}F^{\un d\ov a\ov b}\}+2D^{\ov a}F^{\un d\un f}{}_{\un g}G^{\ov b\ov d\un e\ov c\un g}+2D^{\ov b}F^{\un e\un f}{}_{\un g}G^{\ov a\ov d\un d\ov c\un g}-10D^{\ov b}F^{\un f\ov c}{}_{\ov e}G^{\ov a\ov e\un d\ov d\un e}+2D^{\un f}F_{\un g}{}^{\ov a\ov b}G^{\un e\ov d\un g\ov c\un d}-2D_{\un g}F^{\un e\ov a\ov b}G^{\un f\ov c\un d\ov d\un g}%
-2D_{\ov e}F^{\ov c\un e\un f}G^{\ov d\ov a\ov b\ov e\un d}-2D_{\ov e}F^{\un e\ov a\ov b}G^{\ov e\ov c\un f\ov d\un d}-D_{\ov e}F^{\un f\ov a\ov b}G^{\un d\ov c\ov d\ov e\un e}+14D_{\ov e}F^{\un f\ov b\ov c}G^{\ov e\ov d\un e\ov a\un d}-D^{\un d}D_{\ov e}F^{\un f\ov a\ov b}G^{\ov c\ov d\ov e\un e}+6D_{\un g}D^{\ov d}F^{\un f\ov a\ov b}G^{\ov c\un d\un e\un g}\big)+F_{\ov c\un f\un g}\big(D^{\un f}F^{\un e\ov b}{}_{\ov d}\{2G^{\ov c\ov d\un g\ov a\un d}+2\tilde G^{\ov a\ov d\un d\ov c\un g}-2G^{\un d\ov a\ov d\ov c\un g}+2G^{\un g\ov a\ov d\ov c\un d}-2G^{\un d\ov c\un g\ov a\ov d}+2G^{\un g\ov c\un d\ov a\ov d}\}+G^{\ov b\un f}{}_{\ov d}{}^{\un d}\{-4D^{\ov c}D^{\un e}F^{\un g\ov a\ov d}+2D^{\ov c}D^{\un g}F^{\un e\ov a\ov d}+6D^{\un g}D^{\ov c}F^{\un e\ov a\ov d}\}+D^{\ov c}F^{\un e\ov a}{}_{\ov d}\{18G^{\un g\ov b\un d\ov d\un f}-6G^{\un g\ov d\un d\ov b\un f}\}+D^{\ov c}F^{\un g\ov a}{}_{\ov d}\{4G^{\un d\ov d\un e\ov b\un f}-4G^{\un e\ov d\un d\ov b\un f}\}+D^{\ov c}F_{\ov d}{}^{\un e\un g}\{-2G^{\un d\ov a\ov b\ov d\un f}-2G^{\un d\ov d\un f\ov a\ov b}\}+D^{\un g}F^{\ov c\un e}{}_{\un h}\{-4G^{\un d\ov b\un h\ov a\un f}+4G^{\un h\ov b\un d\ov a\un f}\}+D^{\un d}D_{\un h}F^{\un f\ov a\ov b}\{-G^{\ov c\un g\un e\un h}+2G^{\ov c\un h\un e\un g}\}+G^{\ov c\ov a\un g}{}_{\ov d}{}^{\un f}\{4D^{\un d}F^{\un e\ov b\ov d}-4D^{\un e}F^{\un d\ov b\ov d}\}+G^{\ov a\un d}{}_{\ov d}{}^{\un f}\{-4D^{\ov c}D^{\un e}F^{\un g\ov b\ov d}+2D^{\ov c}D^{\un g}F^{\un e\ov b\ov d}\}+G^{\ov b\un e}{}_{\ov d}{}^{\un f}\{-12D^{\un d}D^{\ov c}F^{\un g\ov a\ov d}+20D^{\un g}D^{\ov c}F^{\un d\ov a\ov d}\}+G^{\un d\un f}\{D^{\un e}D^{\ov c}F^{\un g\ov a\ov b}-D^{\un g}D^{\ov c}F^{\un e\ov a\ov b}\}-D^{\ov c}F^{\un d\ov a\ov b}G^{\un g\un e\un f}+12D^{\ov c}F^{\un d\ov a}{}_{\ov d}G^{\un g\ov d\un e\ov b\un f}%
+D^{\ov c}F^{\un e\ov a\ov b}G^{\un g\un d\un f}+6D^{\un g}F^{\un e\ov b\ov c}G^{\ov a\un d\un f}-2D_{\ov d}F^{\ov c\un e\un g}\tilde G^{\ov a\ov b\un f\ov d\un d}+2D^{\ov c}D_{\ov d}F^{\un g\ov a\ov b}G^{\ov d\un d\un e\un f}+D_{\un h}D^{\un d}F^{\un f\ov a\ov b}G^{\ov c\un g\un e\un h}\big)+D_{\ov c}F_{\un f}{}^{\ov b}{}_{\ov d}\big(F^{\un d\ov a}{}_{\ov e}\{24\tilde G^{\ov e\ov d\un f\ov c\un e}+4G^{\un f\ov e\ov d\ov c\un e}-24G^{\un f\ov c\un e\ov e\ov d}\}+F^{\un d\un f}{}_{\un g}\{4G^{\ov c\ov d\un g\ov a\un e}+4\tilde G^{\ov a\ov d\un e\ov c\un g}-4G^{\un e\ov c\un g\ov a\ov d}\}+F^{\un e\ov a}{}_{\ov e}\{4\tilde G^{\ov e\ov d\un d\ov c\un f}+2G^{\un f\ov e\ov d\ov c\un d}+6G^{\un f\ov c\un d\ov e\ov d}\}+F^{\ov c\un d}{}_{\un g}\{-12G^{\un e\ov a\un f\ov d\un g}-2G^{\un g\ov d\un f\ov a\un e}\}+D^{\ov c}F^{\un e\ov d}{}_{\ov e}\{-24G^{\ov a\un d\ov e\un f}-4G^{\ov a\un f\ov e\un d}\}+D^{\un d}F_{\un g}{}^{\ov a\ov d}\{-4G^{\ov c\un f\un e\un g}+8G^{\ov c\un g\un e\un f}\}+D^{\un e}F_{\un g}{}^{\ov a\ov d}\{-12G^{\ov c\un d\un f\un g}+4\tilde G^{\ov c\un g\un d\un f}\}+D_{\un g}F^{\ov c\un e\un f}\{-8G^{\ov a\un d\ov d\un g}-4G^{\ov a\un g\ov d\un d}\}-2D^{\ov c}F^{\un d\ov a\ov d}G^{\un e\un f}+12D^{\ov c}F^{\un d\ov d}{}_{\ov e}G^{\ov a\un e\ov e\un f}-18D^{\ov c}F^{\un e\ov a}{}_{\ov e}G^{\ov d\un d\ov e\un f}-4D^{\ov c}F^{\un e\un f}{}_{\un g}G^{\ov a\un g\ov d\un d}+4D^{\ov c}F^{\un f\ov a}{}_{\ov e}G^{\ov d\un d\ov e\un e}-4D^{\ov c}F^{\un f\ov d}{}_{\ov e}G^{\ov a\un e\ov e\un d}+2D_{\un g}F^{\ov c\un d\un f}G^{\ov a\un e\ov d\un g}+4D_{\un g}F^{\un d\ov a\ov d}G^{\ov c\un f\un e\un g}+14D_{\un g}F^{\un f\ov a\ov d}G^{\ov c\un d\un e\un g}+24D_{\ov e}F^{\un d\ov a\ov d}G^{\ov c\un e\ov e\un f}\big)+D_{\ov c}F_{\un f}{}^{\ov a\ov b}\big(F^{\un d}{}_{\ov d\ov e}\{-\tilde G^{\ov d\ov e\un e\ov c\un f}%
+2\tilde G^{\ov d\ov e\un f\ov c\un e}+G^{\un e\ov d\ov e\ov c\un f}+G^{\un e\ov c\un f\ov d\ov e}-G^{\un f\ov c\un e\ov d\ov e}\}+F^{\ov c\un d}{}_{\un g}\{G^{\un e\un f\un g}-G^{\un f\un e\un g}\}+D^{\ov c}F_{\ov d}{}^{\un e}{}_{\un g}\{-2G^{\ov d\un d\un f\un g}-2G^{\ov d\un g\un d\un f}\}+D^{\un f}F_{\ov d}{}^{\un e}{}_{\un g}\{2G^{\ov c\un d\ov d\un g}-4G^{\ov c\un g\ov d\un d}\}+D_{\un g}F_{\ov d}{}^{\un e\un f}\{2G^{\ov c\un d\ov d\un g}+2G^{\ov c\un g\ov d\un d}\}+D_{\ov d}F^{\ov c\un e}{}_{\un g}\{-2G^{\ov d\un d\un f\un g}-2G^{\ov d\un g\un d\un f}\}+G^{\ov c}{}_{\un g}{}^{\un e}{}_{\un h}\{-2D^{\un d}F^{\un f\un g\un h}+2D^{\un h}F^{\un d\un f\un g}\}-F^{\un e}{}_{\ov d\ov e}\tilde G^{\ov d\ov e\un f\ov c\un d}+2D^{\ov c}F^{\un d}{}_{\ov d\ov e}G^{\ov d\un f\ov e\un e}-4D^{\ov c}F^{\un e}{}_{\ov d\ov e}G^{\ov d\un f\ov e\un d}-2D^{\ov c}F^{\un f}{}_{\ov d\ov e}G^{\ov d\un d\ov e\un e}-2D_{\ov d}F_{\ov e}{}^{\un e\un f}G^{\ov c\ov e\ov d\un d}\big)+F^{\un d\ov a}{}_{\ov c}\big(D_{\un f}F_{\ov d}{}^{\un e}{}_{\un g}\{8\tilde G^{\ov c\ov b\un f\ov d\un g}-12\tilde G^{\ov c\ov b\un g\ov d\un f}-8G^{\un f\ov c\ov b\ov d\un g}+8G^{\un g\ov c\ov b\ov d\un f}-8G^{\un f\ov d\un g\ov c\ov b}+8G^{\un g\ov d\un f\ov c\ov b}\}+D_{\un f}F_{\un g}{}^{\ov b}{}_{\ov d}\{20G^{\un e\ov d\un f\ov c\un g}+4G^{\un f\ov d\un g\ov c\un e}-4G^{\un g\ov d\un f\ov c\un e}\}+D_{\un f}F^{\un e}{}_{\un g\un h}\{-4G^{\un f\ov b\un g\ov c\un h}+4G^{\un g\ov b\un f\ov c\un h}\}+D_{\ov d}F_{\ov e}{}^{\un e}{}_{\un f}\{4G^{\ov d\ov c\ov b\ov e\un f}+4G^{\ov e\ov c\ov b\ov d\un f}\}+D_{\un f}D_{\ov d}F_{\un g}{}^{\ov b\ov c}\{12G^{\ov d\un f\un e\un g}-8G^{\ov d\un g\un e\un f}\}+G^{\ov b}{}_{\un f\ov d\un g}\{-4D^{\un g}D^{\un e}F^{\un f\ov c\ov d}+2D^{\un g}D^{\un f}F^{\un e\ov c\ov d}\}+18D_{\un f}D_{\ov d}F^{\un e\ov b}{}_{\ov e}G^{\ov c\ov e\ov d\un f}\big)%
+F_{\ov c}{}^{\un d}{}_{\un f}\big(G^{\ov a}{}_{\un g\ov d}{}^{\un f}\{-4D^{\ov c}D^{\un e}F^{\un g\ov b\ov d}+2D^{\ov c}D^{\un g}F^{\un e\ov b\ov d}+6D^{\un g}D^{\ov c}F^{\un e\ov b\ov d}\}+G^{\ov b\un f}{}_{\ov d\un g}\{-6D^{\ov c}D^{\un e}F^{\un g\ov a\ov d}+6D^{\ov c}D^{\un g}F^{\un e\ov a\ov d}+14D^{\un g}D^{\ov c}F^{\un e\ov a\ov d}\}+D^{\ov c}F_{\ov d}{}^{\un e}{}_{\un g}\{-2G^{\un g\ov a\ov b\ov d\un f}-2G^{\un g\ov d\un f\ov a\ov b}\}+D_{\un g}F^{\ov c\un e}{}_{\un h}\{4G^{\un g\ov b\un h\ov a\un f}-4G^{\un h\ov b\un g\ov a\un f}\}+G^{\ov a\un e}{}_{\ov d\un g}\{2D^{\un f}D^{\ov c}F^{\un g\ov b\ov d}-2D^{\un g}D^{\ov c}F^{\un f\ov b\ov d}\}-2D^{\un f}F_{\un g}{}^{\ov b}{}_{\ov d}G^{\ov c\ov a\un e\ov d\un g}+2D_{\un g}F^{\un e\ov b\ov c}G^{\ov a\un g\un f}-2D_{\un g}F^{\un e\ov b}{}_{\ov d}G^{\ov c\ov d\un f\ov a\un g}-2D_{\ov d}F^{\ov c\un e}{}_{\un g}\tilde G^{\ov a\ov b\un f\ov d\un g}+2D^{\ov c}D^{\ov b}F^{\un e}{}_{\ov d\ov e}G^{\ov d\ov e\ov a\un f}+2D_{\un g}D_{\un h}F^{\un f\ov a\ov b}G^{\ov c\un h\un e\un g}\big)+D_{\un f}F_{\un g\ov c\ov d}\big(G^{\ov c\ov d\ov a\un f}\{2D^{\un d}F^{\ov b\un e\un g}-2D^{\un e}F^{\ov b\un d\un g}\}-2F^{\ov a\un d\un f}G^{\ov b\ov d\un e\ov c\un g}-2F^{\ov b\un e\un f}G^{\ov a\ov d\un d\ov c\un g}+2D^{\ov b}F^{\un e\ov c\ov d}G^{\ov a\un f\un d\un g}+2D^{\ov b}F^{\un f\ov c\ov d}G^{\ov a\un e\un d\un g}-3D^{\un d}F^{\un f\ov a\ov b}G^{\ov c\un g\ov d\un e}+26D^{\un d}F^{\un f\ov b\ov d}G^{\ov a\un e\ov c\un g}+4D^{\un d}F^{\un g\ov a\ov b}G^{\ov c\un f\ov d\un e}-28D^{\un d}F^{\un g\ov b\ov d}G^{\ov a\un e\ov c\un f}+\tfrac{5}{2}D^{\un e}F^{\un f\ov a\ov b}G^{\ov c\un g\ov d\un d}-48D^{\un e}F^{\un f\ov b\ov d}G^{\ov a\un d\ov c\un g}-3D^{\un e}F^{\un g\ov a\ov b}G^{\ov c\un f\ov d\un d}+48D^{\un e}F^{\un g\ov b\ov d}G^{\ov a\un d\ov c\un f}%
-8D^{\un g}F^{\un e\ov b\ov c}G^{\ov a\un f\ov d\un d}\big)+D_{\ov c}F_{\un f}{}^{\ov a}{}_{\ov d}\big(F^{\un d\ov b}{}_{\ov e}\{12G^{\ov c\ov d\un f\ov e\un e}-12\tilde G^{\ov d\ov e\un e\ov c\un f}+8G^{\un e\ov d\ov e\ov c\un f}+8G^{\un e\ov c\un f\ov d\ov e}\}+D^{\ov c}F^{\un d\ov b}{}_{\ov e}\{-32G^{\ov d\un e\ov e\un f}+16G^{\ov d\un f\ov e\un e}\}+D_{\ov e}F^{\un e\ov b\ov d}\{12G^{\ov c\un d\ov e\un f}-6G^{\ov c\un f\ov e\un d}\}-6F^{\un e\ov b}{}_{\ov e}G^{\ov c\ov e\un d\ov d\un f}-D^{\ov c}F^{\un e\ov b\ov d}G^{\un d\un f}-10D^{\ov c}F^{\un e\ov b}{}_{\ov e}G^{\ov d\un f\ov e\un d}+12D^{\un d}F_{\un g}{}^{\ov b\ov d}\tilde G^{\ov c\un e\un f\un g}+12D^{\un f}F_{\un g}{}^{\ov b\ov d}G^{\ov c\un d\un e\un g}-2D_{\un g}F^{\un e\ov b\ov d}G^{\ov c\un d\un f\un g}+12D_{\ov e}F^{\un d\ov b\ov d}G^{\ov c\un f\ov e\un e}\big)+G_{\ov c\un f\ov d\un g}\big(F^{\un d\ov c\ov d}\{-3D^{\un e}D^{\un f}F^{\un g\ov a\ov b}-D^{\un g}D^{\un e}F^{\un f\ov a\ov b}+2D^{\un g}D^{\un f}F^{\un e\ov a\ov b}\}+F^{\ov b\un e\un g}\{-8D^{\un d}D^{\ov a}F^{\un f\ov c\ov d}+12D^{\un f}D^{\ov a}F^{\un d\ov c\ov d}\}+F^{\un d\ov b\ov d}\{-12D^{\un f}D^{\un e}F^{\un g\ov a\ov c}+7D^{\un f}D^{\un g}F^{\un e\ov a\ov c}\}+F^{\un e\ov b\ov d}\{2D^{\un f}D^{\un d}F^{\un g\ov a\ov c}-3D^{\un f}D^{\un g}F^{\un d\ov a\ov c}\}+D^{\un e}F^{\un f\ov a\ov b}\{-\tfrac{1}{2}D^{\un d}F^{\un g\ov c\ov d}+3D^{\un g}F^{\un d\ov c\ov d}\}+12F^{\ov a\un d\un g}D^{\un f}D^{\ov b}F^{\un e\ov c\ov d}+12F^{\ov b\un d\un g}D^{\un e}D^{\ov a}F^{\un f\ov c\ov d}+2D^{\ov c}F^{\un d\ov a\ov b}D^{\un f}F^{\ov d\un e\un g}-4D^{\ov d}F^{\un d\ov a\ov b}D^{\un f}F^{\ov c\un e\un g}\big)+F^{\un e\ov a}{}_{\ov c}\big(D_{\un f}F_{\ov d}{}^{\un d}{}_{\un g}\{-2\tilde G^{\ov c\ov b\un f\ov d\un g}+2\tilde G^{\ov c\ov b\un g\ov d\un f}%
+2G^{\un f\ov c\ov b\ov d\un g}-2G^{\un g\ov c\ov b\ov d\un f}+2G^{\un f\ov d\un g\ov c\ov b}-2G^{\un g\ov d\un f\ov c\ov b}\}+D_{\un f}F^{\un d}{}_{\un g\un h}\{2G^{\un f\ov b\un g\ov c\un h}-2G^{\un g\ov b\un f\ov c\un h}\}+D_{\un f}D_{\ov d}F_{\un g}{}^{\ov b\ov c}\{-2G^{\ov d\un f\un d\un g}+2G^{\ov d\un g\un d\un f}\}+G^{\ov b}{}_{\un f\ov d\un g}\{2D^{\un g}D^{\un d}F^{\un f\ov c\ov d}-D^{\un g}D^{\un f}F^{\un d\ov c\ov d}\}+2D^{\ov b}F_{\un f\ov d\ov e}G^{\un f\ov c\un d\ov d\ov e}+2D_{\un f}D^{\ov c}F^{\un d}{}_{\ov d\ov e}G^{\ov d\ov e\ov b\un f}\big)+F^{\un d}{}_{\ov c\ov d}\big(G^{\ov a}{}_{\un f}{}^{\ov b}{}_{\un g}\{-3D^{\un e}D^{\un g}F^{\un f\ov c\ov d}-D^{\un f}D^{\un e}F^{\un g\ov c\ov d}+2D^{\un f}D^{\un g}F^{\un e\ov c\ov d}\}+D_{\un f}F^{\ov d\un e}{}_{\un g}\{2G^{\un f\ov c\un g\ov a\ov b}-2G^{\un g\ov c\un f\ov a\ov b}\}+G^{\ov a}{}_{\un f}{}^{\ov d}{}_{\un g}\{-8D^{\un f}D^{\un e}F^{\un g\ov b\ov c}+5D^{\un f}D^{\un g}F^{\un e\ov b\ov c}\}+2D_{\ov e}F^{\ov c\un e}{}_{\un f}G^{\ov d\ov a\ov b\ov e\un f}-4D_{\un f}D^{\ov d}F_{\un g}{}^{\ov a\ov b}G^{\ov c\un g\un e\un f}+4D_{\un f}D^{\un e}F_{\un g}{}^{\ov a\ov d}G^{\ov b\un g\ov c\un f}\big)+D_{\ov c}F_{\un f\ov d\ov e}\big(D^{\ov a}F^{\un f\ov d\ov e}\{4G^{\ov b\un d\ov c\un e}-2G^{\ov b\un e\ov c\un d}\}-6D^{\ov a}F^{\un d\ov d\ov e}G^{\ov b\un e\ov c\un f}-6D^{\ov b}F^{\un e\ov d\ov e}G^{\ov a\un d\ov c\un f}-2D^{\ov c}F^{\un d\ov a\ov b}G^{\ov d\un f\ov e\un e}+22D^{\ov c}F^{\un d\ov a\ov d}G^{\ov b\un e\ov e\un f}-20D^{\ov c}F^{\un e\ov a\ov d}G^{\ov b\un d\ov e\un f}+14D^{\ov c}F^{\un e\ov b\ov e}G^{\ov a\un f\ov d\un d}-\tfrac{1}{2}D^{\un e}F^{\un f\ov a\ov b}G^{\ov d\ov e\ov c\un d}+18D^{\un f}F^{\un e\ov b\ov e}G^{\ov a\ov d\ov c\un d}\big)+G^{\ov b}{}_{\ov c}{}^{\un e}{}_{\ov d\un f}\big(8F^{\un d\un f}{}_{\un g}D^{\ov a}F^{\un g\ov c\ov d}%
-16G^{\ov a\ov c\un d\ov d\un f}+12G^{\ov a\ov c\un f\ov d\un d}+16G^{\ov a\ov d\un d\ov c\un f}-6G^{\ov a\ov d\un f\ov c\un d}-12\tilde G^{\ov d\ov c\un f\ov a\un d}-8G^{\un d\ov d\ov c\ov a\un f}+16G^{\un f\ov d\ov c\ov a\un d}-8G^{\un d\ov a\un f\ov d\ov c}+12G^{\un f\ov a\un d\ov d\ov c}\big)+G_{\ov c\ov d}{}^{\ov a}{}_{\un f}\big(F^{\ov b\un f}{}_{\un g}\{-D^{\un d}D^{\un e}F^{\un g\ov c\ov d}+D^{\un e}D^{\un d}F^{\un g\ov c\ov d}\}+F^{\un d\ov b}{}_{\ov e}\{-2D^{\un e}D^{\ov e}F^{\un f\ov c\ov d}+4D^{\un f}D^{\ov e}F^{\un e\ov c\ov d}\}-2F^{\ov b\un d}{}_{\un g}D^{\un e}D^{\un f}F^{\un g\ov c\ov d}+2F^{\ov b\un e}{}_{\un g}D^{\un d}D^{\un f}F^{\un g\ov c\ov d}+8D^{\ov b}F^{\un d\ov d}{}_{\ov e}D^{\un f}F^{\un e\ov c\ov e}+2D^{\un d}F_{\un g}{}^{\ov c\ov d}D^{\un f}F^{\ov b\un e\un g}-2D^{\un e}F_{\un g}{}^{\ov c\ov d}D^{\un f}F^{\ov b\un d\un g}\big)+G^{\un e\ov b}{}_{\un f\ov c\un g}\big(-24G^{\un d\ov a\ov c\un f\un g}+16G^{\un f\ov a\ov c\un d\un g}+12G^{\un d\ov a\un f\ov c\un g}-24G^{\un d\ov a\un g\ov c\un f}-16G^{\un d\ov c\un f\ov a\un g}-20G^{\un f\ov a\un d\ov c\un g}+20G^{\un f\ov a\un g\ov c\un d}+20G^{\un f\ov c\un d\ov a\un g}+28G^{\un g\ov a\un d\ov c\un f}\big)+D^{\ov b}F_{\un f\ov c\ov d}\big(F^{\un d\un f}{}_{\un g}\{-2\tilde G^{\ov c\ov d\un g\ov a\un e}-2G^{\un e\ov a\un g\ov c\ov d}\}-8F^{\ov a\un e}{}_{\un g}G^{\un f\ov d\un d\ov c\un g}-D^{\ov a}F^{\un d\ov c\ov d}G^{\un e\un f}+4D^{\un e}F^{\un f\ov a}{}_{\ov e}G^{\ov c\ov d\ov e\un d}+2D^{\un e}F_{\un g}{}^{\ov c\ov d}\tilde G^{\ov a\un g\un d\un f}+12D^{\un f}F^{\un e\ov d}{}_{\ov e}G^{\ov c\ov e\ov a\un d}+8D_{\ov e}F^{\un e\ov c\ov d}G^{\ov a\un d\ov e\un f}\big)+G_{\ov c\ov d\un f}{}^{\ov b\un e}\big(12G^{\ov c\ov d\un d\ov a\un f}-20G^{\ov c\ov d\un f\ov a\un d}-20\tilde G^{\ov a\ov d\un d\ov c\un f}%
+12\tilde G^{\ov a\ov d\un f\ov c\un d}+12G^{\un d\ov a\ov d\ov c\un f}-14G^{\un f\ov a\ov d\ov c\un d}+12G^{\un d\ov c\un f\ov a\ov d}-18G^{\un f\ov c\un d\ov a\ov d}\big)+G_{\ov c\un f}{}^{\un e}{}_{\un g}\big(F^{\un f\un g}{}_{\un h}\{-4D^{\un d}D^{\ov c}F^{\un h\ov a\ov b}+2D^{\un h}D^{\ov c}F^{\un d\ov a\ov b}\}+D^{\un f}F_{\un h}{}^{\ov a\ov b}\{-2D^{\un d}F^{\ov c\un g\un h}+2D^{\un g}F^{\ov c\un d\un h}\}-2F^{\un d\un f}{}_{\un h}D^{\un g}D^{\ov c}F^{\un h\ov a\ov b}-8D^{\ov c}F^{\un d\ov b}{}_{\ov d}D^{\un g}F^{\un f\ov a\ov d}-2D^{\un d}F_{\un h}{}^{\ov a\ov b}D^{\un f}F^{\ov c\un g\un h}+2D^{\un f}F^{\ov c\un d}{}_{\un h}D^{\un g}F^{\un h\ov a\ov b}\big)+G_{\ov c\ov d\ov e\un f}\big(F^{\un e\ov c\ov d}\{D^{\un d}D^{\ov e}F^{\un f\ov a\ov b}-D^{\un f}D^{\ov e}F^{\un d\ov a\ov b}\}+2F^{\ov a\un d\un f}D^{\ov b}D^{\ov e}F^{\un e\ov c\ov d}+2F^{\ov b\un e\un f}D^{\ov a}D^{\ov e}F^{\un d\ov c\ov d}-16F^{\un d\ov b\ov d}D^{\un e}D^{\ov e}F^{\un f\ov a\ov c}-6D^{\ov b}F^{\un d\ov c\ov d}D^{\un e}F^{\un f\ov a\ov e}-2D^{\ov d}F^{\un d\ov a\ov b}D^{\ov e}F^{\ov c\un e\un f}\big)+G^{\ov b}{}_{\ov c\un f\ov d}{}^{\un e}\big(20G^{\ov a\ov c\un d\ov d\un f}-10G^{\ov a\ov d\un d\ov c\un f}+16\tilde G^{\ov d\ov c\un f\ov a\un d}+8G^{\un d\ov d\ov c\ov a\un f}-8G^{\un f\ov d\ov c\ov a\un d}+8G^{\un d\ov a\un f\ov d\ov c}-8G^{\un f\ov a\un d\ov d\ov c}\big)+\tilde G_{\ov c\ov d\un f}{}^{\ov b\un e}\big(-12G^{\ov a\ov d\un d\ov c\un f}+8G^{\ov a\ov d\un f\ov c\un d}-6\tilde G^{\ov c\ov d\un f\ov a\un d}-4G^{\un d\ov c\ov d\ov a\un f}+6G^{\un f\ov c\ov d\ov a\un d}-4G^{\un d\ov a\un f\ov c\ov d}+6G^{\un f\ov a\un d\ov c\ov d}\big)+G_{\ov c\un f}{}^{\un d}\big(-4G^{\ov c\ov b\un e\ov a\un f}+2G^{\ov c\ov b\un f\ov a\un e}+\tilde G^{\ov a\ov b\un e\ov c\un f}-G^{\un e\ov a\ov b\ov c\un f}%
+G^{\un f\ov a\ov b\ov c\un e}-G^{\un e\ov c\un f\ov a\ov b}+G^{\un f\ov c\un e\ov a\ov b}\big)+G_{\ov c\un f}{}^{\un e}\big(2G^{\ov c\ov b\un d\ov a\un f}-2G^{\ov c\ov b\un f\ov a\un d}-\tilde G^{\ov a\ov b\un d\ov c\un f}+G^{\un d\ov a\ov b\ov c\un f}-G^{\un f\ov a\ov b\ov c\un d}+G^{\un d\ov c\un f\ov a\ov b}-G^{\un f\ov c\un d\ov a\ov b}\big)+G_{\un f}{}^{\ov b}{}_{\un g\ov c}{}^{\un e}\big(4G^{\un d\ov a\un g\ov c\un f}-16G^{\un f\ov a\un d\ov c\un g}+4G^{\un f\ov a\un g\ov c\un d}-12G^{\un f\ov c\un g\ov a\un d}-4G^{\un g\ov a\un f\ov c\un d}+4G^{\un g\ov c\un d\ov a\un f}+12G^{\un g\ov c\un f\ov a\un d}\big)+F^{\ov b}{}_{\un f\un g}\big(G_{\ov c}{}^{\un e}{}_{\ov d}{}^{\un f}\{-8D^{\un d}D^{\ov a}F^{\un g\ov c\ov d}+8D^{\un g}D^{\ov a}F^{\un d\ov c\ov d}\}+G^{\ov a}{}_{\un h}{}^{\un f}\{-2D^{\un d}F^{\un e\un g\un h}+2D^{\un e}F^{\un d\un g\un h}\}+4D^{\ov a}F^{\un e}{}_{\ov c\ov d}G^{\un g\ov c\un d\ov d\un f}+8D^{\un e}D^{\ov a}F^{\un g}{}_{\ov c\ov d}G^{\ov c\un d\ov d\un f}\big)+D_{\un f}F_{\un g}{}^{\ov b}{}_{\ov c}\big(-4D^{\un d}F^{\un f\ov a\ov c}G^{\un e\un g}+16D^{\un d}F^{\un f\ov c}{}_{\ov d}G^{\ov a\un e\ov d\un g}-18D^{\un d}F^{\un g\ov c}{}_{\ov d}G^{\ov a\un e\ov d\un f}+4D^{\un e}F^{\un f\ov a\ov c}G^{\un d\un g}-\tfrac{5}{2}D^{\un e}F^{\un g\ov a\ov c}G^{\un d\un f}+16D^{\un e}F^{\un g\ov c}{}_{\ov d}G^{\ov a\un d\ov d\un f}\big)+G_{\ov c}{}^{\ov b\un e}{}_{\ov d\un f}\big(-22G^{\ov c\ov d\un f\ov a\un d}-38\tilde G^{\ov a\ov d\un d\ov c\un f}+6\tilde G^{\ov a\ov d\un f\ov c\un d}+2G^{\un d\ov a\ov d\ov c\un f}-20G^{\un f\ov a\ov d\ov c\un d}-16G^{\un f\ov c\un d\ov a\ov d}\big)+G_{\ov c}{}^{\ov b}{}_{\un f\ov d}{}^{\un e}\big(28G^{\ov c\ov d\un f\ov a\un d}+16\tilde G^{\ov a\ov d\un d\ov c\un f}-12G^{\un d\ov a\ov d\ov c\un f}+12G^{\un f\ov a\ov d\ov c\un d}%
-12G^{\un d\ov c\un f\ov a\ov d}+12G^{\un f\ov c\un d\ov a\ov d}\big)+G^{\un e}{}_{\ov c\un f}{}^{\ov a}{}_{\ov d}\big(8G^{\ov c\ov b\un f\ov d\un d}-16G^{\ov c\ov d\un f\ov b\un d}+16\tilde G^{\ov d\ov b\un d\ov c\un f}-8\tilde G^{\ov d\ov b\un f\ov c\un d}-12G^{\un f\ov b\ov d\ov c\un d}-12G^{\un f\ov c\un d\ov b\ov d}\big)+G_{\un f}{}^{\ov b\un e}{}_{\ov c\un g}\big(14G^{\un d\ov a\ov c\un f\un g}-12G^{\un d\ov a\un f\ov c\un g}+14G^{\un d\ov a\un g\ov c\un f}+16G^{\un d\ov c\un f\ov a\un g}+16G^{\un f\ov a\un d\ov c\un g}-12G^{\un g\ov c\un d\ov a\un f}\big)+G_{\un f}{}^{\ov b}{}_{\un g}{}^{\ov a\un d}\big(-G^{\un e\un f\un g}-2G^{\un e\un g\un f}+2G^{\un f\un e\un g}+2G^{\un f\un g\un e}+G^{\un g\un e\un f}-2G^{\un g\un f\un e}\big)+G_{\un f\ov c\un g}{}^{\ov a\un e}\big(4G^{\un f\ov c\ov b\un g\un d}+2G^{\un g\ov b\ov c\un f\un d}-2G^{\un d\ov b\un f\ov c\un g}+4G^{\un f\ov b\un g\ov c\un d}-20G^{\un g\ov b\un d\ov c\un f}-4G^{\un g\ov b\un f\ov c\un d}\big)+D^{\ov a}F_{\un f\ov c\ov d}\big(F^{\un d\ov b}{}_{\ov e}\{-2G^{\un e\ov e\un f\ov c\ov d}+4G^{\un f\ov e\un e\ov c\ov d}\}-4F^{\un e\ov b}{}_{\ov e}\tilde G^{\ov c\ov d\un d\ov e\un f}-\tfrac{1}{2}D^{\ov b}F^{\un e\ov c\ov d}G^{\un d\un f}-2D^{\un e}F_{\un g}{}^{\ov c\ov d}G^{\ov b\un d\un f\un g}\big)+G_{\ov c\ov d}{}^{\un e\ov a}{}_{\un f}\big(-32G^{\ov c\ov b\un d\ov d\un f}+28\tilde G^{\ov d\ov b\un d\ov c\un f}-4G^{\un d\ov d\ov b\ov c\un f}+12G^{\un f\ov d\ov b\ov c\un d}+12G^{\un f\ov c\un d\ov d\ov b}\big)+G^{\un e}{}_{\ov c\ov d}{}^{\ov a}{}_{\un f}\big(8G^{\ov b\ov d\un d\ov c\un f}-8G^{\ov b\ov d\un f\ov c\un d}+6\tilde G^{\ov c\ov d\un f\ov b\un d}-6G^{\un f\ov c\ov d\ov b\un d}-6G^{\un f\ov b\un d\ov c\ov d}\big)+G_{\un f\ov c\ov d}{}^{\ov b\un e}\big(16G^{\ov a\ov d\un d\ov c\un f}-4G^{\ov a\ov d\un f\ov c\un d}%
+6\tilde G^{\ov c\ov d\un f\ov a\un d}+4G^{\un d\ov c\ov d\ov a\un f}+4G^{\un d\ov a\un f\ov c\ov d}\big)+G^{\un d}{}_{\ov c\un f}{}^{\ov a}{}_{\ov d}\big(10\tilde G^{\ov b\ov d\un e\ov c\un f}-8\tilde G^{\ov b\ov d\un f\ov c\un e}-12G^{\un e\ov b\ov d\ov c\un f}-8G^{\un e\ov c\un f\ov b\ov d}-8G^{\un f\ov c\un e\ov d\ov b}\big)+G^{\un e\ov a}{}_{\un f\ov c\ov d}\big(12G^{\ov b\ov d\un d\ov c\un f}-8G^{\ov b\ov d\un f\ov c\un d}+6\tilde G^{\ov c\ov d\un f\ov b\un d}-6G^{\un f\ov c\ov d\ov b\un d}-6G^{\un f\ov b\un d\ov c\ov d}\big)+G_{\un f}{}^{\ov b\un e}{}_{\ov c\ov d}\big(12G^{\ov a\ov d\un d\ov c\un f}-4G^{\ov a\ov d\un f\ov c\un d}+6\tilde G^{\ov c\ov d\un f\ov a\un d}+4G^{\un d\ov c\ov d\ov a\un f}+4G^{\un d\ov a\un f\ov c\ov d}\big)+G_{\un f}{}^{\ov a\un e}{}_{\ov c\un g}\big(-14G^{\un f\ov c\ov b\un d\un g}+18G^{\un f\ov b\un g\ov c\un d}+2G^{\un f\ov c\un g\ov b\un d}-8G^{\un g\ov b\un f\ov c\un d}-20G^{\un g\ov c\un f\ov b\un d}\big)+G_{\un f}{}^{\ov b}{}_{\un g}{}^{\ov a\un e}\big(\tfrac{1}{2}G^{\un d\un f\un g}-G^{\un f\un d\un g}-G^{\un f\un g\un d}-\tfrac{3}{2}G^{\un g\un d\un f}+G^{\un g\un f\un d}\big)+D_{\un f}F^{\un e\ov b}{}_{\ov c}\big(F^{\un f}{}_{\un g\un h}\{-2G^{\un g\ov a\un d\ov c\un h}+2G^{\un g\ov c\un d\ov a\un h}\}-\tfrac{7}{2}D^{\un d}F_{\un g}{}^{\ov a\ov c}G^{\un f\un g}+6D_{\ov d}F^{\un d\ov c}{}_{\ov e}G^{\ov a\ov e\ov d\un f}\big)+G^{\ov a}{}_{\un f\ov c\un g}\big(2F^{\un e\ov c}{}_{\ov d}D^{\un f}D^{\un g}F^{\un d\ov b\ov d}+4D^{\un e}F^{\un g\ov b}{}_{\ov d}D^{\un f}F^{\un d\ov c\ov d}+4D^{\un f}F^{\un e\ov c}{}_{\ov d}D^{\un g}F^{\un d\ov b\ov d}-8D_{\ov d}F^{\un d\ov b\ov c}D^{\ov d}F^{\un e\un f\un g}\big)+G^{\un d\ov a}{}_{\ov c\ov d\un f}\big(10\tilde G^{\ov b\ov c\un e\ov d\un f}-12G^{\un e\ov b\ov c\ov d\un f}-8G^{\un e\ov d\un f\ov b\ov c}%
-8G^{\un f\ov d\un e\ov c\ov b}\big)+G_{\un f}{}^{\ov a\un d\ov b}{}_{\un g}\big(-6G^{\un e\un f\un g}+4G^{\un f\un e\un g}+2G^{\un f\un g\un e}+G^{\un g\un f\un e}\big)+G_{\un f\ov c\un g}{}^{\ov a\un d}\big(-12G^{\un f\ov c\ov b\un g\un e}+12G^{\un e\ov c\un f\ov b\un g}+8G^{\un f\ov c\un g\ov b\un e}-8G^{\un g\ov c\un f\ov b\un e}\big)+G_{\ov c}{}^{\ov b}{}_{\un f\ov d}{}^{\un d}\big(-12G^{\ov c\ov d\un f\ov a\un e}+6\tilde G^{\ov d\ov a\un e\ov c\un f}+12G^{\un e\ov a\ov d\ov c\un f}\big)+G_{\ov c\ov d\un f}{}^{\ov a\un d}\big(18\tilde G^{\ov d\ov b\un e\ov c\un f}-4G^{\un f\ov d\ov b\ov c\un e}+24G^{\un f\ov c\un e\ov d\ov b}\big)+G_{\un f\ov c}{}^{\un d\ov a}{}_{\ov d}\big(-14\tilde G^{\ov b\ov d\un e\ov c\un f}+8\tilde G^{\ov b\ov d\un f\ov c\un e}+16G^{\un e\ov b\ov d\ov c\un f}\big)+G_{\un f}{}^{\ov a\un d}{}_{\ov c\un g}\big(20G^{\un e\ov b\ov c\un f\un g}+16G^{\un f\ov c\ov b\un e\un g}-2G^{\un f\ov c\un g\ov b\un e}\big)+G_{\un f}{}^{\ov a\un e\ov b}{}_{\un g}\big(-4G^{\un f\un d\un g}-\tfrac{3}{2}G^{\un f\un g\un d}+\tfrac{1}{2}G^{\un g\un f\un d}\big)+G_{\un f\ov c}{}^{\un e\ov a}{}_{\un g}\big(-12G^{\un d\ov b\un g\ov c\un f}+20G^{\un g\ov b\un d\ov c\un f}-4G^{\un g\ov c\un d\ov b\un f}\big)+G^{\un e}{}_{\un f\un g}\big(-G^{\un d\ov a\ov b\un f\un g}+G^{\un f\ov a\ov b\un d\un g}+4G^{\un d\ov a\un f\ov b\un g}\big)+F^{\ov b\un d}{}_{\un f}\big(-6D^{\un e}F_{\un g}{}^{\ov a}{}_{\ov c}G^{\ov c\un g\un f}+6D^{\un e}F_{\un g\ov c\ov d}G^{\ov a\ov c\un g\ov d\un f}\big)+F^{\ov b\un e}{}_{\un f}\big(4D^{\un d}F_{\un g}{}^{\ov a}{}_{\ov c}G^{\ov c\un g\un f}-2D^{\un d}F_{\un g\ov c\ov d}G^{\ov a\ov c\un g\ov d\un f}\big)+D_{\un f}F_{\ov c}{}^{\un d}{}_{\un g}\big(-2F^{\un e\ov b}{}_{\ov d}G^{\ov c\ov d\un g\ov a\un f}-2D^{\ov c}F_{\ov d}{}^{\un e\un f}G^{\ov a\ov b\ov d\un g}\big)%
+G^{\ov a}{}_{\ov c\ov d}{}^{\ov b}{}_{\un f}\big(-8G^{\un d\ov c\un e\ov d\un f}+8G^{\un e\ov c\un d\ov d\un f}\big)+G_{\ov c\ov d\ov e}{}^{\ov b\un e}\big(4G^{\ov a\ov d\ov e\ov c\un d}+4G^{\ov c\ov d\ov e\ov a\un d}\big)+G_{\ov c}{}^{\ov a\un d}{}_{\ov d\un f}\big(-24G^{\un e\ov c\un f\ov d\ov b}+20G^{\un f\ov c\un e\ov d\ov b}\big)+G_{\ov c}{}^{\ov a\un e}{}_{\ov d\un f}\big(24G^{\ov c\ov b\un d\ov d\un f}+12G^{\un d\ov c\un f\ov d\ov b}\big)+G_{\ov c}{}^{\un d}{}_{\un f}\big(\tfrac{1}{2}G^{\un e\ov a\ov b\ov c\un f}-4G^{\un e\ov a\ov c\ov b\un f}\big)+G_{\ov c}{}^{\un e}{}_{\un f}\big(-G^{\un d\ov a\ov b\ov c\un f}+4G^{\un d\ov a\ov c\ov b\un f}\big)+G^{\un d}{}_{\ov c\ov d}{}^{\ov a}{}_{\un f}\big(-4G^{\un e\ov c\ov d\ov b\un f}-4G^{\un e\ov b\un f\ov c\ov d}\big)+G^{\un e\ov a}{}_{\ov c\ov d\un f}\big(-20G^{\ov d\ov c\un f\ov b\un d}+20\tilde G^{\ov c\ov b\un d\ov d\un f}\big)+G_{\un f\ov c\ov d}{}^{\ov a\un e}\big(4G^{\un f\ov c\ov d\ov b\un d}+4G^{\un f\ov b\un d\ov c\ov d}\big)+G_{\un f\ov c}{}^{\ov a}{}_{\un g}{}^{\un e}\big(8G^{\un g\ov b\un d\ov c\un f}-4G^{\un g\ov c\un d\ov b\un f}\big)+G^{\un d\ov a}{}_{\un f\ov c\ov d}\big(-4G^{\un e\ov c\ov d\ov b\un f}-4G^{\un e\ov b\un f\ov c\ov d}\big)+G_{\un f}{}^{\ov a\un e}{}_{\ov c\ov d}\big(4G^{\un f\ov c\ov d\ov b\un d}+4G^{\un f\ov b\un d\ov c\ov d}\big)+G_{\un f\ov c}{}^{\un e\ov a}{}_{\ov d}\big(8G^{\un f\ov b\ov d\ov c\un d}+8G^{\un f\ov c\un d\ov b\ov d}\big)+G^{\un e\ov a}{}_{\un f\ov c\un g}\big(-8G^{\un f\ov c\un g\ov b\un d}+28G^{\un g\ov c\un f\ov b\un d}\big)+G_{\un f\ov c}{}^{\un d\ov a}{}_{\un g}\big(-4G^{\un e\ov b\ov c\un f\un g}-8G^{\un f\ov c\un e\ov b\un g}\big)+G_{\un f\un g}\big(2D^{\ov a}F_{\ov c}{}^{\un d\un f}D^{\ov b}F^{\ov c\un e\un g}+2D_{\ov c}F^{\ov a\un d\un f}D^{\ov c}F^{\ov b\un e\un g}\big)%
+G_{\un f}{}^{\un e}{}_{\un g}\big(G^{\un d\ov a\ov b\un f\un g}-G^{\un f\ov a\ov b\un d\un g}\big)+4F^{\ov a}{}_{\un f\un g}D^{\un g}D^{\ov b}F^{\un e}{}_{\ov c\ov d}G^{\ov c\un d\ov d\un f}+12F^{\un d\ov b}{}_{\ov c}D_{\un f}F_{\ov d}{}^{\un e}{}_{\un g}G^{\ov d\ov c\un g\ov a\un f}+8F^{\un d}{}_{\un f\un g}D_{\ov c}F^{\un e\ov b}{}_{\ov d}G^{\ov c\ov a\un f\ov d\un g}-2F^{\un e}{}_{\ov c\ov d}D_{\un f}F_{\un g}{}^{\ov a\ov b}G^{\un d\ov d\un f\ov c\un g}-2D^{\un d}F_{\ov c\un f\un g}D^{\ov c}F_{\ov d}{}^{\un e\un g}G^{\ov a\ov b\ov d\un f}+22G_{\ov c}{}^{\ov b\un d}{}_{\ov d\un f}G^{\ov c\ov d\un f\ov a\un e}+18\tilde G^{\ov a}{}_{\ov c}{}^{\un d}{}_{\ov d\un f}\tilde G^{\ov c\ov b\un e\ov d\un f}+8\tilde G^{\ov a}{}_{\ov c\un f\ov d}{}^{\un d}G^{\un f\ov d\un e\ov b\ov c}-12\tilde G_{\ov c}{}^{\ov a\un d}{}_{\ov d\un f}G^{\un f\ov d\un e\ov c\ov b}-G^{\ov a\un d}{}_{\un f}G^{\ov b\un e\un f}+16G^{\un e\ov b}{}_{\ov c\ov d\un f}G^{\un f\ov a\ov c\ov d\un d}+8G^{\un d}{}_{\ov c}{}^{\ov b}{}_{\un f\un g}G^{\un e\ov c\un f\ov a\un g}-G^{\un e\ov a\ov b}{}_{\un f\un g}G^{\un f\un d\un g}-G_{\un f}{}^{\ov a\ov b\un e}{}_{\un g}G^{\un d\un f\un g}-14G^{\un d\ov a}{}_{\un f\ov c\un g}G^{\un g\ov c\un f\ov b\un e}+2G^{\un d\ov b}{}_{\un f}{}^{\ov a}{}_{\un g}G^{\un g\un f\un e}-8G^{\un d\ov b}{}_{\un f\ov c\un g}G^{\un f\ov a\un g\ov c\un e}-3G^{\un e\ov b}{}_{\un f}{}^{\ov a}{}_{\un g}G^{\un f\un g\un d}\big]$\allowbreak\ 
$+F_{\un d\ov a\ov b}\big[F_{\un e\ov c\ov d}\big(D_{\un f}D_{\un g}F^{\un d\ov b\ov c}\{-6G^{\un f\ov a\ov d\un g\un e}+6G^{\un e\ov d\un f\ov a\un g}-2G^{\un e\ov d\un g\ov a\un f}-2G^{\un f\ov d\un e\ov a\un g}-6G^{\un f\ov d\un g\ov a\un e}+6G^{\un g\ov d\un f\ov a\un e}\}+D_{\un f}D^{\un d}F_{\un g}{}^{\ov b\ov c}\{16G^{\un f\ov a\ov d\un g\un e}-8G^{\un e\ov d\un f\ov a\un g}+10G^{\un e\ov d\un g\ov a\un f}+12G^{\un f\ov d\un g\ov a\un e}-12G^{\un g\ov d\un f\ov a\un e}\}+D^{\ov b}F_{\ov e}{}^{\un e}{}_{\un f}\{-2F^{\ov a\un d}{}_{\un g}D^{\un f}D^{\ov e}F^{\un g\ov c\ov d}+2F^{\ov e\un f}{}_{\un g}D^{\un d}D^{\ov a}F^{\un g\ov c\ov d}+2F^{\un d\ov a}{}_{\ov f}D^{\ov f}D^{\ov e}F^{\un f\ov c\ov d}+4F^{\un d\ov e}{}_{\ov f}D^{\ov a}D^{\ov f}F^{\un f\ov c\ov d}\}+D^{\ov b}D^{\un e}F_{\un f}{}^{\ov d}{}_{\ov e}\{-4\tilde G^{\ov c\ov e\un f\ov a\un d}+4G^{\un f\ov c\ov e\ov a\un d}-4G^{\un d\ov a\un f\ov c\ov e}+4G^{\un f\ov a\un d\ov c\ov e}\}+D^{\ov b}D_{\un f}F^{\un e\ov d}{}_{\ov e}\{2\tilde G^{\ov c\ov e\un f\ov a\un d}-2G^{\un f\ov c\ov e\ov a\un d}+2G^{\un d\ov a\un f\ov c\ov e}-2G^{\un f\ov a\un d\ov c\ov e}\}+D_{\un f}D_{\ov e}F^{\un d\ov b\ov c}\{-6\tilde G^{\ov a\ov d\un f\ov e\un e}-6G^{\un e\ov a\ov d\ov e\un f}-2G^{\un f\ov a\ov d\ov e\un e}-2G^{\un e\ov e\un f\ov a\ov d}\}+D_{\ov e}D^{\un d}F_{\un f}{}^{\ov b\ov c}\{-4\tilde G^{\ov a\ov d\un e\ov e\un f}+8\tilde G^{\ov a\ov d\un f\ov e\un e}+4G^{\un e\ov a\ov d\ov e\un f}+4G^{\un e\ov e\un f\ov a\ov d}\}+D_{\ov e}D_{\un f}F^{\un d\ov b\ov c}\{2\tilde G^{\ov a\ov d\un e\ov e\un f}-4\tilde G^{\ov a\ov d\un f\ov e\un e}-2G^{\un e\ov a\ov d\ov e\un f}-2G^{\un e\ov e\un f\ov a\ov d}\}+G^{\ov a}{}_{\un f}{}^{\ov d}{}_{\un g}\{-2D^{\un f}D^{\un d}D^{\un e}F^{\un g\ov b\ov c}+D^{\un f}D^{\un d}D^{\un g}F^{\un e\ov b\ov c}%
-4D^{\un f}D^{\un e}D^{\un d}F^{\un g\ov b\ov c}+2D^{\un f}D^{\un e}D^{\un g}F^{\un d\ov b\ov c}\}+G_{\un f}{}^{\ov a}{}_{\un g}{}^{\ov c\ov d}\{2D^{\un f}D^{\un d}F^{\ov b\un e\un g}+D^{\un f}D^{\un g}F^{\ov b\un d\un e}-2D^{\un g}D^{\un d}F^{\ov b\un e\un f}-D^{\un g}D^{\un f}F^{\ov b\un d\un e}\}+D_{\ov e}F^{\ov b\un e}{}_{\un f}\{-2F^{\ov a\un d}{}_{\un g}D^{\un f}D^{\ov e}F^{\un g\ov c\ov d}+2F^{\ov e\un f}{}_{\un g}D^{\un d}D^{\ov a}F^{\un g\ov c\ov d}+2F^{\un d\ov a}{}_{\ov f}D^{\ov e}D^{\ov f}F^{\un f\ov c\ov d}\}+D^{\un e}D^{\ov a}F_{\un f}{}^{\ov c}{}_{\ov e}\{-8\tilde G^{\ov d\ov e\un f\ov b\un d}+4G^{\un f\ov d\ov e\ov b\un d}+4G^{\un f\ov b\un d\ov d\ov e}\}+D^{\un e}D_{\ov e}F_{\un f}{}^{\ov a\ov d}\{-10G^{\ov e\ov b\un d\ov c\un f}-12G^{\ov e\ov c\un f\ov b\un d}+12G^{\un d\ov b\ov c\ov e\un f}\}+D_{\un f}D_{\un g}F^{\un e\ov b\ov d}\{4G^{\un g\ov c\ov a\un f\un d}-4G^{\un f\ov c\un d\ov a\un g}+6G^{\un g\ov c\un d\ov a\un f}\}+D_{\un f}D_{\ov e}F^{\un e\ov a\ov d}\{4G^{\ov e\ov b\un d\ov c\un f}+6G^{\ov e\ov c\un f\ov b\un d}-8\tilde G^{\ov b\ov c\un d\ov e\un f}\}+G^{\ov a}{}_{\un f}{}^{\un e}{}_{\un g}\{D^{\un f}D^{\un d}D^{\ov b}F^{\un g\ov c\ov d}-2D^{\un g}D^{\un d}D^{\ov b}F^{\un f\ov c\ov d}+D^{\un g}D^{\un f}D^{\ov b}F^{\un d\ov c\ov d}\}+F_{\un f\ov e\ov f}\{2D^{\ov a}F^{\ov d\un d\un f}D^{\ov b}D^{\ov c}F^{\un e\ov e\ov f}+2D^{\ov b}F^{\ov c\un e\un f}D^{\ov a}D^{\ov d}F^{\un d\ov e\ov f}\}+D^{\un d}D_{\ov e}F_{\un f}{}^{\ov a\ov d}\{16\tilde G^{\ov b\ov c\un f\ov e\un e}-16G^{\un f\ov e\un e\ov b\ov c}\}+D^{\un d}D_{\ov e}F_{\un f}{}^{\ov b\ov c}\{-2\tilde G^{\ov a\ov d\un e\ov e\un f}+8G^{\un e\ov e\un f\ov a\ov d}\}+D_{\un f}D^{\un e}F_{\un g}{}^{\ov b\ov d}\{-8G^{\un g\ov c\ov a\un f\un d}-12G^{\un g\ov c\un d\ov a\un f}\}+G^{\ov b\ov c\ov d}{}_{\ov e\un f}\{2D^{\un d}D^{\ov e}F^{\ov a\un e\un f}%
+2D^{\un f}D^{\ov e}F^{\ov a\un d\un e}\}+G_{\ov e}{}^{\ov d}{}_{\ov f}{}^{\ov a\un d}\{4D^{\ov b}D^{\ov e}F^{\un e\ov c\ov f}+4D^{\ov e}D^{\ov b}F^{\un e\ov c\ov f}\}+G^{\ov a\ov d\un d}{}_{\ov e\un f}\{-2D^{\ov b}D^{\un e}F^{\un f\ov c\ov e}-4D^{\un f}D^{\ov b}F^{\un e\ov c\ov e}\}+G_{\ov e}{}^{\ov d}{}_{\un f}{}^{\ov a\un d}\{-4D^{\ov e}D^{\un e}F^{\un f\ov b\ov c}+2D^{\ov e}D^{\un f}F^{\un e\ov b\ov c}\}+G^{\un d\ov a}{}_{\un f}{}^{\ov c}{}_{\ov e}\{-8D^{\un e}D^{\ov b}F^{\un f\ov d\ov e}+4D^{\un f}D^{\ov b}F^{\un e\ov d\ov e}\}+G^{\un e\ov a}{}_{\un f}{}^{\ov c}{}_{\ov e}\{-8D^{\un d}D^{\ov b}F^{\un f\ov d\ov e}+4D^{\un f}D^{\ov b}F^{\un d\ov d\ov e}\}+2D^{\ov b}D^{\ov c}F^{\un e}{}_{\ov e\ov f}G^{\ov d\ov e\ov f\ov a\un d}+4D^{\un d}D^{\ov a}F_{\un f}{}^{\ov d}{}_{\ov e}G^{\un f\ov b\un e\ov e\ov c}+4D_{\un f}D^{\ov a}F^{\un e\ov c}{}_{\ov e}\tilde G^{\ov d\ov e\un f\ov b\un d}-3D_{\un f}D^{\un e}F_{\un g}{}^{\ov a\ov c}G^{\un g\ov b\un d\ov d\un f}-4D_{\un f}D_{\ov e}F^{\un d\ov c\ov d}G^{\un f\ov a\un e\ov b\ov e}-D_{\un f}D_{\ov e}F^{\un e\ov a\ov b}G^{\un f\ov c\ov d\ov e\un d}\big)+F_{\ov c\un e\un f}\big(G^{\ov a}{}_{\un g\ov d}{}^{\un e}\{4D^{\un f}D^{\ov c}D^{\un d}F^{\un g\ov b\ov d}-2D^{\un f}D^{\ov c}D^{\un g}F^{\un d\ov b\ov d}+4D^{\un f}D^{\un d}D^{\ov c}F^{\un g\ov b\ov d}-2D^{\un f}D^{\un g}D^{\ov c}F^{\un d\ov b\ov d}-4D^{\un g}D^{\ov c}D^{\un d}F^{\un f\ov b\ov d}+2D^{\un g}D^{\ov c}D^{\un f}F^{\un d\ov b\ov d}-2D^{\un g}D^{\un d}D^{\ov c}F^{\un f\ov b\ov d}\}+G^{\ov b\un e}{}_{\ov d\un g}\{2D^{\un f}D^{\ov c}D^{\un d}F^{\un g\ov a\ov d}+2D^{\un f}D^{\un d}D^{\ov c}F^{\un g\ov a\ov d}-4D^{\un g}D^{\ov c}D^{\un d}F^{\un f\ov a\ov d}+2D^{\un g}D^{\ov c}D^{\un f}F^{\un d\ov a\ov d}-4D^{\un g}D^{\un d}D^{\ov c}F^{\un f\ov a\ov d}+2D^{\un g}D^{\un f}D^{\ov c}F^{\un d\ov a\ov d}\}%
+D_{\un g}D^{\un d}F^{\un e\ov b}{}_{\ov d}\{-6\tilde G^{\ov a\ov d\un g\ov c\un f}-8G^{\un f\ov a\ov d\ov c\un g}+8G^{\un g\ov a\ov d\ov c\un f}-8G^{\un f\ov c\un g\ov a\ov d}+8G^{\un g\ov c\un f\ov a\ov d}\}+D_{\un g}D^{\un e}F^{\un d\ov b}{}_{\ov d}\{2\tilde G^{\ov a\ov d\un g\ov c\un f}+2G^{\un f\ov a\ov d\ov c\un g}-2G^{\un g\ov a\ov d\ov c\un f}+2G^{\un f\ov c\un g\ov a\ov d}-2G^{\un g\ov c\un f\ov a\ov d}\}+G_{\un g}{}^{\ov b}{}_{\un h}{}^{\ov a\un e}\{-4D^{\un g}D^{\un f}F^{\ov c\un d\un h}+2D^{\un g}D^{\un h}F^{\ov c\un d\un f}+4D^{\un h}D^{\un f}F^{\ov c\un d\un g}-2D^{\un h}D^{\un g}F^{\ov c\un d\un f}\}+D^{\ov c}D_{\ov d}F^{\un f\ov b}{}_{\ov e}\{-4G^{\ov d\ov a\un d\ov e\un e}+4G^{\un d\ov a\ov e\ov d\un e}+4G^{\un d\ov d\un e\ov a\ov e}\}+D^{\un f}D^{\ov c}F_{\un g}{}^{\ov a}{}_{\ov d}\{12G^{\un d\ov b\un g\ov d\un e}+2G^{\un e\ov b\un d\ov d\un g}-4G^{\un g\ov b\un d\ov d\un e}\}+D_{\un g}D^{\ov c}F^{\un f\ov a}{}_{\ov d}\{-8G^{\un d\ov b\un g\ov d\un e}-8G^{\un d\ov d\un g\ov b\un e}-2G^{\un e\ov b\un d\ov d\un g}\}+D^{\ov b}D^{\ov c}F^{\un f}{}_{\ov d\ov e}\{-4G^{\ov a\ov d\un d\ov e\un e}+2\tilde G^{\ov d\ov e\un e\ov a\un d}\}+D^{\ov c}D^{\ov b}F^{\un f}{}_{\ov d\ov e}\{-4\tilde G^{\ov d\ov e\un d\ov a\un e}+2G^{\un d\ov a\un e\ov d\ov e}\}+D^{\un d}D_{\ov d}F^{\un e\ov a}{}_{\ov e}\{8G^{\ov c\ov b\ov e\ov d\un f}+8G^{\ov d\ov b\ov e\ov c\un f}\}+D^{\un f}D^{\ov c}F_{\ov d}{}^{\un d}{}_{\un g}\{2G^{\un g\ov a\ov b\ov d\un e}+2G^{\un g\ov d\un e\ov a\ov b}\}+D_{\un g}D^{\ov c}F^{\un d\ov a}{}_{\ov d}\{-4G^{\un f\ov b\un g\ov d\un e}+12G^{\un f\ov d\un g\ov b\un e}\}+D_{\un g}D^{\ov c}F_{\ov d}{}^{\un d\un f}\{-2G^{\un g\ov a\ov b\ov d\un e}-2G^{\un g\ov d\un e\ov a\ov b}\}+D_{\ov d}D^{\ov c}F^{\un f\ov a}{}_{\ov e}\{-8G^{\ov d\ov e\un d\ov b\un e}-8\tilde G^{\ov b\ov e\un e\ov d\un d}\}%
+G^{\ov c\ov b\un f}{}_{\ov d\un g}\{-8D^{\un g}D^{\un d}F^{\un e\ov a\ov d}+2D^{\un g}D^{\un e}F^{\un d\ov a\ov d}\}+\tilde G^{\ov a\ov b\un e}{}_{\ov d\un g}\{2D^{\un f}D^{\ov d}F^{\ov c\un d\un g}-2D^{\un g}D^{\ov d}F^{\ov c\un d\un f}\}+G_{\ov d\un g}{}^{\un d\un e}\{2D^{\un f}D^{\ov c}D^{\ov d}F^{\un g\ov a\ov b}-2D^{\un g}D^{\ov c}D^{\ov d}F^{\un f\ov a\ov b}\}+G_{\un g\ov d}{}^{\un d\ov a\un e}\{16D^{\un f}D^{\ov c}F^{\un g\ov b\ov d}-12D^{\un g}D^{\ov c}F^{\un f\ov b\ov d}\}+G^{\un d}{}_{\un g}{}^{\un e}\{D^{\un f}D^{\ov c}F^{\un g\ov a\ov b}-D^{\un g}D^{\ov c}F^{\un f\ov a\ov b}\}+2D^{\un d}D_{\un g}F^{\un e\ov a}{}_{\ov d}\tilde G^{\ov b\ov d\un g\ov c\un f}-D_{\un g}D^{\un d}F^{\un f\ov b\ov c}G^{\ov a\un g\un e}-4D_{\ov d}D^{\ov c}F^{\un f\ov b}{}_{\ov e}G^{\ov d\ov a\un d\ov e\un e}\big)+D_{\ov c}F_{\un e\ov d\ov e}\big(D^{\ov c}F^{\ov e\un d}{}_{\un f}\{2\tilde G^{\ov a\ov b\un f\ov d\un e}+2G^{\un e\ov a\ov b\ov d\un f}-2G^{\un f\ov a\ov b\ov d\un e}+2G^{\un e\ov d\un f\ov a\ov b}-2G^{\un f\ov d\un e\ov a\ov b}\}+D^{\ov c}F_{\un f}{}^{\ov d\ov e}\{2G^{\un d\ov a\un e\ov b\un f}+G^{\un e\ov b\un d\ov a\un f}\}+D^{\ov e}F^{\un d\ov a}{}_{\ov f}\{4G^{\ov c\ov b\ov f\ov d\un e}+4G^{\ov d\ov b\ov f\ov c\un e}\}+D^{\ov c}D^{\ov e}F_{\un f}{}^{\ov a\ov b}\{2G^{\ov d\un e\un d\un f}-4G^{\ov d\un f\un d\un e}\}+G^{\ov a\un e\ov d}{}_{\un f}\{8D^{\ov c}D^{\un d}F^{\un f\ov b\ov e}-4D^{\ov c}D^{\un f}F^{\un d\ov b\ov e}\}+G^{\ov a}{}_{\un f}{}^{\ov e\un e}\{10D^{\un d}D^{\ov c}F^{\un f\ov b\ov d}-6D^{\un f}D^{\ov c}F^{\un d\ov b\ov d}\}+G^{\ov b\un d\ov c}{}_{\un f}\{-4D^{\un e}D^{\ov a}F^{\un f\ov d\ov e}+2D^{\un f}D^{\ov a}F^{\un e\ov d\ov e}\}+G^{\ov b\un d\ov d}{}_{\un f}\{-12D^{\un e}D^{\ov c}F^{\un f\ov a\ov e}+8D^{\un f}D^{\ov c}F^{\un e\ov a\ov e}\}+G^{\ov b}{}_{\un f}{}^{\ov d\un e}\{4D^{\ov c}D^{\un d}F^{\un f\ov a\ov e}%
-2D^{\ov c}D^{\un f}F^{\un d\ov a\ov e}\}+G^{\ov d}{}_{\un f}{}^{\ov e\un d}\{-2D^{\un e}D^{\ov c}F^{\un f\ov a\ov b}+2D^{\un f}D^{\ov c}F^{\un e\ov a\ov b}\}+G^{\ov a\un d\un e}{}_{\un f}\{2D^{\ov b}D^{\ov c}F^{\un f\ov d\ov e}+2D^{\ov c}D^{\ov b}F^{\un f\ov d\ov e}\}-4D^{\ov b}F^{\ov c\un e}{}_{\un f}G^{\ov a\ov d\un d\ov e\un f}+8D^{\ov c}F^{\ov d\un d}{}_{\un f}G^{\ov e\ov b\un f\ov a\un e}+4D^{\ov c}F^{\ov d\un e}{}_{\un f}G^{\ov e\ov a\un d\ov b\un f}+2D^{\ov c}F^{\un e\ov d}{}_{\ov f}G^{\ov e\ov a\ov b\ov f\un d}+8D_{\ov f}F^{\un d\ov b\ov e}G^{\ov f\ov d\ov a\ov c\un e}+D_{\ov f}F^{\un e\ov d\ov e}G^{\ov c\ov a\ov b\ov f\un d}-4D^{\ov b}D^{\ov c}F^{\un e\ov e}{}_{\ov f}G^{\ov d\ov f\ov a\un d}+2D^{\ov b}D_{\ov f}F^{\un e\ov d\ov e}G^{\ov c\ov f\ov a\un d}+4D^{\ov c}D^{\ov d}F^{\un e\ov b}{}_{\ov f}G^{\ov a\ov f\ov e\un d}-4D^{\ov c}D_{\ov f}F^{\un e\ov a\ov b}G^{\ov d\ov f\ov e\un d}-2D^{\un e}D_{\un f}F^{\un d\ov b\ov e}G^{\ov a\ov d\ov c\un f}+D_{\un f}D^{\un d}F^{\un e\ov b\ov c}G^{\ov d\ov e\ov a\un f}-2D_{\ov f}D^{\ov a}F^{\un d\ov d\ov e}G^{\ov c\ov f\ov b\un e}+4D_{\ov f}D^{\ov e}F^{\un e\ov a\ov b}G^{\ov c\ov f\ov d\un d}\big)+F^{\un d}{}_{\un e\un f}\big(D_{\un g}D_{\un h}F^{\un f\ov a}{}_{\ov c}\{8G^{\un e\ov b\un g\ov c\un h}-4G^{\un e\ov c\un g\ov b\un h}-4G^{\un g\ov c\un h\ov b\un e}+4G^{\un h\ov c\un g\ov b\un e}\}+D_{\un g}D_{\ov c}F^{\un f\ov a}{}_{\ov d}\{4\tilde G^{\ov d\ov b\un g\ov c\un e}+8G^{\un e\ov d\ov b\ov c\un g}+8G^{\un e\ov c\un g\ov d\ov b}-12G^{\un g\ov c\un e\ov d\ov b}\}+G_{\un g}{}^{\un f}{}_{\un h}\{\tfrac{1}{2}D^{\un e}D^{\un g}F^{\un h\ov a\ov b}-D^{\un e}D^{\un h}F^{\un g\ov a\ov b}-\tfrac{1}{2}D^{\un g}D^{\un e}F^{\un h\ov a\ov b}+D^{\un g}D^{\un h}F^{\un e\ov a\ov b}\}+D^{\un e}D_{\ov c}F_{\un g}{}^{\ov b}{}_{\ov d}\{-8G^{\ov c\ov a\un f\ov d\un g}%
-8G^{\ov c\ov d\un g\ov a\un f}+8\tilde G^{\ov d\ov a\un f\ov c\un g}\}+D_{\un g}D_{\ov c}F^{\un e\ov b}{}_{\ov d}\{16G^{\ov c\ov a\un f\ov d\un g}+16G^{\ov c\ov d\un g\ov a\un f}-16\tilde G^{\ov d\ov a\un f\ov c\un g}\}+D_{\un g}D^{\ov b}F^{\un f}{}_{\ov c\ov d}\{2G^{\un e\ov a\un g\ov c\ov d}-4G^{\un g\ov a\un e\ov c\ov d}\}+D_{\un g}D^{\un e}F_{\un h}{}^{\ov a}{}_{\ov c}\{-4G^{\un g\ov c\un h\ov b\un f}+4G^{\un h\ov c\un g\ov b\un f}\}+G_{\ov c\un g}{}^{\un f}\{D^{\un e}D^{\ov c}F^{\un g\ov a\ov b}-D^{\un g}D^{\ov c}F^{\un e\ov a\ov b}\}+2D^{\un e}D^{\ov a}F_{\un g\ov c\ov d}G^{\un g\ov b\un f\ov c\ov d}+4D^{\un e}D_{\ov c}F_{\un g}{}^{\ov a}{}_{\ov d}G^{\un g\ov c\un f\ov b\ov d}-2D_{\un g}D^{\un f}F_{\un h}{}^{\ov a}{}_{\ov c}G^{\un e\ov b\un g\ov c\un h}\big)+F^{\un d}{}_{\ov c\ov d}\big(D_{\un e}D_{\ov e}F_{\un f}{}^{\ov a\ov b}\{-\tilde G^{\ov c\ov d\un e\ov e\un f}+\tilde G^{\ov c\ov d\un f\ov e\un e}+G^{\un e\ov c\ov d\ov e\un f}-G^{\un f\ov c\ov d\ov e\un e}+G^{\un e\ov e\un f\ov c\ov d}-G^{\un f\ov e\un e\ov c\ov d}\}+D_{\un e}D_{\un f}F_{\un g}{}^{\ov a\ov b}\{-\tfrac{3}{4}G^{\un e\ov d\un f\ov c\un g}+2G^{\un e\ov d\un g\ov c\un f}+\tfrac{3}{4}G^{\un f\ov d\un e\ov c\un g}-2G^{\un g\ov d\un e\ov c\un f}\}+D_{\un e}D_{\ov e}F_{\un f}{}^{\ov a\ov d}\{-8\tilde G^{\ov b\ov c\un e\ov e\un f}+12\tilde G^{\ov b\ov c\un f\ov e\un e}+8G^{\un e\ov b\ov c\ov e\un f}-8G^{\un f\ov b\ov c\ov e\un e}\}+D_{\un e}D^{\ov b}F_{\un f}{}^{\ov d}{}_{\ov e}\{-8G^{\un e\ov a\un f\ov c\ov e}+8G^{\un f\ov a\un e\ov c\ov e}\}+D_{\un e}D_{\un f}F_{\un g}{}^{\ov b\ov c}\{4G^{\un e\ov d\un g\ov a\un f}-4G^{\un g\ov d\un e\ov a\un f}\}+D_{\un e}D_{\ov e}F_{\un f}{}^{\ov b\ov c}\{8G^{\un e\ov e\un f\ov a\ov d}-8G^{\un f\ov e\un e\ov a\ov d}\}+D_{\ov e}D_{\ov f}F_{\un e}{}^{\ov b\ov d}\{4G^{\ov e\ov a\ov c\ov f\un e}%
+4G^{\ov f\ov a\ov c\ov e\un e}\}-8D_{\ov e}D^{\ov b}F_{\un e}{}^{\ov c}{}_{\ov f}G^{\ov a\ov d\ov f\ov e\un e}\big)+D_{\ov c}F_{\ov d}{}^{\un d}{}_{\un e}\big(D_{\un f}F^{\ov c\un e}{}_{\un g}\{4G^{\ov d\ov b\un g\ov a\un f}-2\tilde G^{\ov a\ov b\un g\ov d\un f}\}+D_{\un f}F^{\ov d\un e}{}_{\un g}\{4G^{\ov c\ov b\un g\ov a\un f}-2\tilde G^{\ov a\ov b\un g\ov c\un f}\}+D^{\ov c}D_{\ov e}F_{\un f}{}^{\ov a\ov b}\{2G^{\ov d\un e\ov e\un f}-4G^{\ov d\un f\ov e\un e}\}+D_{\ov e}D^{\ov d}F_{\un f}{}^{\ov a\ov b}\{2G^{\ov c\un e\ov e\un f}-4G^{\ov c\un f\ov e\un e}\}+G^{\ov a\ov b}{}_{\ov e\un f}\{-2D^{\un e}D^{\ov c}F^{\un f\ov d\ov e}+2D^{\un f}D^{\ov c}F^{\un e\ov d\ov e}\}+G^{\ov a}{}_{\un f}{}^{\ov b}{}_{\un g}\{-4D^{\un e}D^{\ov c}F^{\ov d\un f\un g}+4D^{\un f}D^{\ov c}F^{\ov d\un e\un g}\}-2D^{\un e}D_{\ov e}F_{\un f}{}^{\ov a\ov b}G^{\ov c\ov e\ov d\un f}+4D_{\un f}D^{\ov c}F^{\un e\ov b}{}_{\ov e}G^{\ov a\ov e\ov d\un f}-2D_{\un f}D^{\ov c}F_{\un g}{}^{\ov a\ov b}G^{\ov d\un f\un e\un g}+4D_{\un f}D^{\ov d}F^{\un e\ov b}{}_{\ov e}G^{\ov a\ov e\ov c\un f}-2D_{\un f}D^{\ov d}F_{\un g}{}^{\ov a\ov b}G^{\ov c\un f\un e\un g}-2D_{\un f}D_{\ov e}F^{\un e\ov a\ov b}G^{\ov d\ov e\ov c\un f}\big)+F^{\un d\ov b}{}_{\ov c}\big(D_{\un e}D_{\un f}F_{\un g}{}^{\ov a}{}_{\ov d}\{-3G^{\un e\ov c\un f\ov d\un g}+8G^{\un e\ov c\un g\ov d\un f}+3G^{\un f\ov c\un e\ov d\un g}-8G^{\un g\ov c\un e\ov d\un f}\}+D_{\un e}D_{\un f}F_{\un g}{}^{\ov c}{}_{\ov d}\{2G^{\un e\ov d\un f\ov a\un g}-4G^{\un e\ov d\un g\ov a\un f}-2G^{\un f\ov d\un e\ov a\un g}+4G^{\un g\ov d\un e\ov a\un f}\}+D_{\un e}D_{\ov d}F_{\un f}{}^{\ov a}{}_{\ov e}\{8\tilde G^{\ov c\ov e\un e\ov d\un f}-12\tilde G^{\ov c\ov e\un f\ov d\un e}-8G^{\un e\ov c\ov e\ov d\un f}+8G^{\un f\ov c\ov e\ov d\un e}\}+D_{\un e}D^{\ov c}F_{\un f\ov d\ov e}\{-2G^{\un e\ov a\un f\ov d\ov e}%
+2G^{\un f\ov a\un e\ov d\ov e}\}+D_{\un e}D_{\ov d}F_{\un f}{}^{\ov c}{}_{\ov e}\{-8G^{\un e\ov d\un f\ov a\ov e}+8G^{\un f\ov d\un e\ov a\ov e}\}\big)+G_{\ov c\un e\ov d\un f}\big(D^{\ov a}F^{\un d\ov c}{}_{\ov e}\{-2D^{\ov b}D^{\un e}F^{\un f\ov d\ov e}+4D^{\ov b}D^{\un f}F^{\un e\ov d\ov e}\}+D^{\ov b}F^{\un d\ov d}{}_{\ov e}\{-8D^{\un e}D^{\ov a}F^{\un f\ov c\ov e}+4D^{\un f}D^{\ov a}F^{\un e\ov c\ov e}\}+D^{\ov b}F^{\un e\un f}{}_{\un g}\{-2D^{\un d}D^{\ov a}F^{\un g\ov c\ov d}+2D^{\un g}D^{\ov a}F^{\un d\ov c\ov d}\}+D^{\ov d}F^{\un d\ov b}{}_{\ov e}\{-8D^{\un e}D^{\ov c}F^{\un f\ov a\ov e}+4D^{\un f}D^{\ov c}F^{\un e\ov a\ov e}\}+D_{\ov e}F^{\un d\ov b\ov c}\{2D^{\ov e}D^{\un e}F^{\un f\ov a\ov d}-4D^{\ov e}D^{\un f}F^{\un e\ov a\ov d}\}-4D^{\ov a}F_{\ov e}{}^{\un d\un f}D^{\ov b}D^{\ov e}F^{\un e\ov c\ov d}+4D^{\ov b}F_{\ov e}{}^{\un e\un f}D^{\ov a}D^{\ov e}F^{\un d\ov c\ov d}-4D_{\ov e}F^{\ov a\un d\un f}D^{\ov e}D^{\ov b}F^{\un e\ov c\ov d}+4D_{\ov e}F^{\ov b\un e\un f}D^{\ov e}D^{\ov a}F^{\un d\ov c\ov d}\big)+D_{\ov c}F^{\ov b}{}_{\un e\un f}\big(G^{\ov c}{}_{\un g}{}^{\un e}\{2D^{\un d}F^{\ov a\un f\un g}-2D^{\un f}F^{\ov a\un d\un g}\}+G^{\un e}{}_{\un g}\{2D^{\un d}D^{\ov c}F^{\ov a\un f\un g}-2D^{\un f}D^{\ov c}F^{\ov a\un d\un g}\}-4D^{\ov a}F^{\un d}{}_{\ov d\ov e}G^{\ov c\ov d\un f\ov e\un e}-2D^{\ov c}F^{\ov a\un d}{}_{\un g}G^{\un f\un g\un e}+2D^{\ov c}F^{\ov a\un f}{}_{\un g}G^{\un d\un g\un e}+2D^{\ov c}F^{\un d\ov a}{}_{\ov d}G^{\ov d\un f\un e}+8D^{\ov c}D^{\ov a}F^{\un f}{}_{\ov d\ov e}G^{\ov d\un d\ov e\un e}\big)+G^{\ov a}{}_{\un e\ov c\un f}\big(D_{\un g}F^{\un e\un f}{}_{\un h}\{-8D^{\un g}D^{\un d}F^{\un h\ov b\ov c}+4D^{\un g}D^{\un h}F^{\un d\ov b\ov c}+8D^{\un h}D^{\un d}F^{\un g\ov b\ov c}-4D^{\un h}D^{\un g}F^{\un d\ov b\ov c}\}+D^{\ov b}F^{\un d}{}_{\ov d\ov e}\{-2D^{\un e}D^{\ov c}F^{\un f\ov d\ov e}%
+4D^{\un f}D^{\ov c}F^{\un e\ov d\ov e}\}+D_{\ov d}F^{\un d\un e}{}_{\un g}\{-4D^{\un f}D^{\ov d}F^{\un g\ov b\ov c}+4D^{\un g}D^{\ov d}F^{\un f\ov b\ov c}\}+4D_{\ov d}F^{\un d\ov c}{}_{\ov e}D^{\un f}D^{\ov d}F^{\un e\ov b\ov e}\big)+D^{\ov b}F_{\ov c\un e\un f}\big(G^{\ov c}{}_{\un g}{}^{\un e}\{2D^{\un d}F^{\ov a\un f\un g}-2D^{\un f}F^{\ov a\un d\un g}\}+G^{\un e}{}_{\un g}\{2D^{\un d}D^{\ov a}F^{\ov c\un f\un g}-2D^{\un f}D^{\ov a}F^{\ov c\un d\un g}\}-2D^{\ov a}F^{\ov c\un d}{}_{\un g}G^{\un f\un g\un e}+2D^{\ov a}F^{\ov c\un f}{}_{\un g}G^{\un d\un g\un e}+2D^{\ov a}F^{\un d\ov c}{}_{\ov d}G^{\ov d\un f\un e}+8D^{\ov a}D^{\ov c}F^{\un f}{}_{\ov d\ov e}G^{\ov d\un d\ov e\un e}\big)+F_{\un e\un f\un g}\big(G_{\ov c\ov d}{}^{\un f\ov a\un g}\{-12D^{\un d}D^{\ov c}F^{\un e\ov b\ov d}+8D^{\un e}D^{\ov c}F^{\un d\ov b\ov d}\}+\tilde G^{\ov b}{}_{\ov c}{}^{\un f}{}_{\ov d}{}^{\un g}\{-8D^{\un d}D^{\ov d}F^{\un e\ov a\ov c}+4D^{\un e}D^{\ov d}F^{\un d\ov a\ov c}\}+G^{\un e}{}_{\ov c\un h}{}^{\ov a\un g}\{4D^{\un h}D^{\un d}F^{\un f\ov b\ov c}-2D^{\un h}D^{\un f}F^{\un d\ov b\ov c}\}\big)+D_{\ov c}D_{\ov d}F_{\un e}{}^{\ov b}{}_{\ov e}\big(F^{\un d\ov a}{}_{\ov f}\{-4G^{\ov c\ov f\ov e\ov d\un e}-4G^{\ov d\ov f\ov e\ov c\un e}\}+4D^{\ov c}F^{\ov d\un e}{}_{\un f}G^{\ov a\un d\ov e\un f}-8D^{\ov c}F^{\un d\ov d}{}_{\ov f}G^{\ov a\ov e\ov f\un e}-4D^{\un d}F^{\ov c\un e}{}_{\un f}G^{\ov a\ov e\ov d\un f}+4D_{\ov f}F^{\un d\ov a\ov e}G^{\ov d\ov f\ov c\un e}\big)+F^{\ov a\un d}{}_{\un e}\big(D^{\ov b}D_{\ov c}F_{\un f\ov d\ov e}\{2G^{\un f\ov d\ov e\ov c\un e}+2G^{\un f\ov c\un e\ov d\ov e}\}+D_{\ov c}D^{\ov b}F_{\un f\ov d\ov e}\{-4G^{\ov c\ov d\un f\ov e\un e}+2\tilde G^{\ov d\ov e\un e\ov c\un f}\}+4D_{\un f}D_{\ov c}F^{\un e}{}_{\ov d\ov e}G^{\ov b\ov d\ov e\ov c\un f}\big)%
+G_{\ov c\ov d\ov e\un e}\big(D^{\ov b}D^{\ov e}F_{\un f}{}^{\ov c\ov d}\{2D^{\un d}F^{\ov a\un e\un f}+2D^{\un f}F^{\ov a\un d\un e}\}+4D^{\ov a}F^{\un d\ov d}{}_{\ov f}D^{\ov e}D^{\ov b}F^{\un e\ov c\ov f}+2D^{\ov a}F^{\un d\ov e}{}_{\ov f}D^{\ov b}D^{\ov f}F^{\un e\ov c\ov d}-2D_{\ov f}F^{\un d\ov a\ov e}D^{\ov f}D^{\ov b}F^{\un e\ov c\ov d}\big)+F^{\ov b\un d}{}_{\un e}\big(D_{\un f}D^{\ov a}F_{\un g\ov c\ov d}\{-4G^{\un f\ov c\un g\ov d\un e}+4G^{\un g\ov c\un f\ov d\un e}\}+D_{\un f}D_{\un g}F^{\un e}{}_{\ov c\ov d}\{G^{\un f\ov a\un g\ov c\ov d}-G^{\un g\ov a\un f\ov c\ov d}\}\big)+D_{\un e}F^{\un d}{}_{\un f\un g}G^{\un g}{}_{\un h}\{-\tfrac{1}{2}D^{\un e}D^{\un f}F^{\un h\ov a\ov b}+D^{\un e}D^{\un h}F^{\un f\ov a\ov b}+\tfrac{1}{2}D^{\un f}D^{\un e}F^{\un h\ov a\ov b}-D^{\un f}D^{\un h}F^{\un e\ov a\ov b}\}+D_{\ov c}F_{\ov d\un e\un f}\big(4D^{\ov c}F^{\ov d\un f}{}_{\un g}G^{\un d\ov a\un e\ov b\un g}+4D^{\ov c}F^{\un d\ov a}{}_{\ov e}G^{\ov d\ov e\un f\ov b\un e}-4D^{\ov d}F^{\un d\ov b}{}_{\ov e}G^{\ov c\ov e\un f\ov a\un e}-4D^{\ov c}D^{\ov d}F^{\un f\ov a}{}_{\ov e}G^{\ov b\un e\ov e\un d}\big)+D_{\un e}F_{\ov c\un f\un g}\big(G^{\ov a\ov b}{}_{\ov d}{}^{\un f}\{-2D^{\un e}D^{\ov c}F^{\ov d\un d\un g}+2D^{\un g}D^{\ov c}F^{\ov d\un d\un e}\}+2D^{\ov c}D_{\ov d}F^{\un g\ov a\ov b}G^{\ov d\un e\un d\un f}\big)+D_{\un e}F_{\un f\un g\un h}G_{\ov c}{}^{\un g\un d\un h}\{-2D^{\un e}D^{\ov c}F^{\un f\ov a\ov b}+2D^{\un f}D^{\ov c}F^{\un e\ov a\ov b}\}-2F^{\un d\ov a}{}_{\ov c}D_{\ov d}D^{\ov b}F_{\un e\ov e\ov f}G^{\ov c\ov e\ov f\ov d\un e}\big]$\allowbreak\ 
$+G_{\ov a\un d\ov b\un e}\big[F_{\ov c}{}^{\un e}{}_{\un f}\big(D_{\ov d}F_{\un g}{}^{\ov a\ov b}\{2D^{\un d}D^{\un f}F^{\un g\ov c\ov d}+2D^{\un d}D^{\un g}F^{\un f\ov c\ov d}+4D^{\un f}D^{\ov c}F^{\ov d\un d\un g}+4D^{\un f}D^{\ov d}F^{\ov c\un d\un g}+2D^{\un f}D^{\un d}F^{\un g\ov c\ov d}-4D^{\un f}D^{\un g}F^{\un d\ov c\ov d}-4D^{\un g}D^{\ov c}F^{\ov d\un d\un f}-4D^{\un g}D^{\ov d}F^{\ov c\un d\un f}+2D^{\un g}D^{\un d}F^{\un f\ov c\ov d}-4D^{\un g}D^{\un f}F^{\un d\ov c\ov d}\}+D^{\ov c}F_{\un g}{}^{\ov a}{}_{\ov d}\{4D^{\un d}D^{\un g}F^{\un f\ov b\ov d}+4D^{\un f}D^{\un d}F^{\un g\ov b\ov d}-8D^{\un f}D^{\un g}F^{\un d\ov b\ov d}-4D^{\un g}D^{\un f}F^{\un d\ov b\ov d}\}+D^{\ov c}F_{\un g}{}^{\ov b}{}_{\ov d}\{4D^{\un d}D^{\un f}F^{\un g\ov a\ov d}-4D^{\un d}D^{\un g}F^{\un f\ov a\ov d}+4D^{\un f}D^{\un d}F^{\un g\ov a\ov d}+4D^{\un f}D^{\un g}F^{\un d\ov a\ov d}\}+F_{\ov d}{}^{\un f}{}_{\un g}\{4D^{\un d}D^{\ov d}D^{\ov c}F^{\un g\ov a\ov b}-4D^{\un g}D^{\ov d}D^{\ov c}F^{\un d\ov a\ov b}\}+D_{\un g}F^{\un d\un f}{}_{\un h}\{4D^{\un g}D^{\ov c}F^{\un h\ov a\ov b}-4D^{\un h}D^{\ov c}F^{\un g\ov a\ov b}\}+D_{\ov d}F^{\un d\ov a}{}_{\ov e}\{4D^{\ov c}D^{\ov d}F^{\un f\ov b\ov e}+4D^{\ov d}D^{\ov c}F^{\un f\ov b\ov e}\}+2D^{\ov a}F^{\un d}{}_{\ov d\ov e}D^{\ov c}D^{\ov b}F^{\un f\ov d\ov e}-8D_{\ov d}F^{\un d\ov b}{}_{\ov e}D^{\ov c}D^{\ov d}F^{\un f\ov a\ov e}+4D_{\ov d}F^{\un f\ov c}{}_{\ov e}D^{\ov d}D^{\ov e}F^{\un d\ov a\ov b}\big)+D_{\un f}D^{\un e}F_{\un g}{}^{\ov b}{}_{\ov c}\big(12G^{\un f\ov a\ov c\un g\un d}+8G^{\un g\ov c\ov a\un f\un d}-12G^{\un d\ov a\un g\ov c\un f}+8G^{\un d\ov c\un f\ov a\un g}-12G^{\un f\ov c\un d\ov a\un g}+8G^{\un f\ov c\un g\ov a\un d}+4G^{\un g\ov a\un d\ov c\un f}+16G^{\un g\ov c\un d\ov a\un f}-8G^{\un g\ov c\un f\ov a\un d}\big)%
+D_{\un f}D_{\un g}F^{\un e\ov b}{}_{\ov c}\big(-6G^{\un f\ov a\ov c\un g\un d}-4G^{\un g\ov c\ov a\un f\un d}+6G^{\un d\ov a\un g\ov c\un f}-6G^{\un d\ov c\un f\ov a\un g}+8G^{\un f\ov c\un d\ov a\un g}-5G^{\un f\ov c\un g\ov a\un d}-2G^{\un g\ov a\un d\ov c\un f}-6G^{\un g\ov c\un d\ov a\un f}+5G^{\un g\ov c\un f\ov a\un d}\big)+D^{\un d}D^{\ov a}F_{\un f\ov c\ov d}\big(4F^{\un e\un f}{}_{\un g}D^{\ov b}F^{\un g\ov c\ov d}+12G^{\ov b\ov d\un e\ov c\un f}-16G^{\ov b\ov d\un f\ov c\un e}-8\tilde G^{\ov c\ov d\un e\ov b\un f}+6\tilde G^{\ov c\ov d\un f\ov b\un e}+6G^{\un e\ov c\ov d\ov b\un f}-6G^{\un f\ov c\ov d\ov b\un e}-6G^{\un f\ov b\un e\ov c\ov d}\big)+\tilde G^{\ov a\ov b}{}_{\un f\ov c\un g}\big(2D^{\un d}D^{\un f}F^{\ov c\un e\un g}-4D^{\un d}D^{\un g}F^{\ov c\un e\un f}+2D^{\un f}D^{\ov c}F^{\un d\un e\un g}+2D^{\un f}D^{\un d}F^{\ov c\un e\un g}-2D^{\un f}D^{\un g}F^{\ov c\un d\un e}-2D^{\un g}D^{\ov c}F^{\un d\un e\un f}-4D^{\un g}D^{\un d}F^{\ov c\un e\un f}-2D^{\un g}D^{\un f}F^{\ov c\un d\un e}\big)+F_{\ov c\un f\un g}\big(D^{\ov c}F^{\un g\ov a}{}_{\ov d}\{6D^{\un d}D^{\un e}F^{\un f\ov b\ov d}-2D^{\un d}D^{\un f}F^{\un e\ov b\ov d}\}+D_{\un h}F^{\un d\un e\un f}\{-2D^{\un g}D^{\ov c}F^{\un h\ov a\ov b}+2D^{\un h}D^{\ov c}F^{\un g\ov a\ov b}\}+D^{\un d}D_{\ov d}F^{\un f\ov a\ov b}\{4D^{\ov c}F^{\ov d\un e\un g}+4D^{\ov d}F^{\ov c\un e\un g}\}+2D^{\ov c}F^{\un g\ov b}{}_{\ov d}D^{\un d}D^{\un e}F^{\un f\ov a\ov d}\big)+D_{\un f}D_{\ov c}F^{\un d\ov a}{}_{\ov d}\big(18G^{\ov c\ov b\un e\ov d\un f}-12G^{\ov c\ov b\un f\ov d\un e}+18G^{\ov c\ov d\un f\ov b\un e}+10\tilde G^{\ov d\ov b\un f\ov c\un e}+18G^{\un e\ov d\ov b\ov c\un f}-2G^{\un f\ov d\ov b\ov c\un e}+14G^{\un e\ov c\un f\ov d\ov b}\big)+G_{\ov c\un f}{}^{\un d}{}_{\un g}\big(-4D^{\un f}D^{\ov c}D^{\un e}F^{\un g\ov a\ov b}%
+2D^{\un f}D^{\ov c}D^{\un g}F^{\un e\ov a\ov b}-4D^{\un f}D^{\un e}D^{\ov c}F^{\un g\ov a\ov b}+2D^{\un f}D^{\un g}D^{\ov c}F^{\un e\ov a\ov b}+4D^{\un g}D^{\ov c}D^{\un e}F^{\un f\ov a\ov b}-2D^{\un g}D^{\ov c}D^{\un f}F^{\un e\ov a\ov b}+2D^{\un g}D^{\un e}D^{\ov c}F^{\un f\ov a\ov b}\big)+D_{\un f}D^{\ov a}F^{\un d}{}_{\ov c\ov d}\big(-2F^{\un e\un f}{}_{\un g}D^{\ov b}F^{\un g\ov c\ov d}-12G^{\ov b\ov d\un e\ov c\un f}+8G^{\ov b\ov d\un f\ov c\un e}+4\tilde G^{\ov c\ov d\un e\ov b\un f}-6\tilde G^{\ov c\ov d\un f\ov b\un e}+4G^{\un f\ov c\ov d\ov b\un e}\big)+D_{\un f}D_{\un g}F^{\un e\ov a}{}_{\ov c}\big(-12G^{\un d\ov b\un f\ov c\un g}+4G^{\un d\ov c\un f\ov b\un g}+16G^{\un f\ov b\un d\ov c\un g}-4G^{\un f\ov c\un d\ov b\un g}+4G^{\un f\ov c\un g\ov b\un d}-4G^{\un g\ov c\un f\ov b\un d}\big)+D_{\ov c}D^{\un e}F_{\un f}{}^{\ov b}{}_{\ov d}\big(-4G^{\ov c\ov d\un f\ov a\un d}-4\tilde G^{\ov a\ov d\un d\ov c\un f}+8\tilde G^{\ov a\ov d\un f\ov c\un d}+4G^{\un d\ov a\ov d\ov c\un f}+4G^{\un d\ov c\un f\ov a\ov d}-8G^{\un f\ov c\un d\ov a\ov d}\big)+D_{\ov c}D_{\un f}F^{\un e\ov b}{}_{\ov d}\big(2G^{\ov c\ov d\un f\ov a\un d}+2\tilde G^{\ov a\ov d\un d\ov c\un f}-4\tilde G^{\ov a\ov d\un f\ov c\un d}-2G^{\un d\ov a\ov d\ov c\un f}-2G^{\un d\ov c\un f\ov a\ov d}+4G^{\un f\ov c\un d\ov a\ov d}\big)+G_{\un f}{}^{\ov a\ov b}{}_{\ov c\un g}\big(-2D^{\un f}D^{\ov c}F^{\un d\un e\un g}-4D^{\un f}D^{\un d}F^{\ov c\un e\un g}-2D^{\un f}D^{\un g}F^{\ov c\un d\un e}+2D^{\un g}D^{\ov c}F^{\un d\un e\un f}+4D^{\un g}D^{\un d}F^{\ov c\un e\un f}+2D^{\un g}D^{\un f}F^{\ov c\un d\un e}\big)+G_{\un f\ov c\un g}{}^{\ov a\ov b}\big(-2D^{\un f}D^{\ov c}F^{\un d\un e\un g}-4D^{\un f}D^{\un d}F^{\ov c\un e\un g}-2D^{\un f}D^{\un g}F^{\ov c\un d\un e}+2D^{\un g}D^{\ov c}F^{\un d\un e\un f}%
+4D^{\un g}D^{\un d}F^{\ov c\un e\un f}+2D^{\un g}D^{\un f}F^{\ov c\un d\un e}\big)+D^{\un d}D_{\ov c}F_{\un f}{}^{\ov a}{}_{\ov d}\big(20G^{\ov c\ov b\un f\ov d\un e}-16G^{\ov c\ov d\un f\ov b\un e}+16\tilde G^{\ov b\ov d\un f\ov c\un e}+16G^{\un e\ov b\ov d\ov c\un f}-4G^{\un f\ov d\ov b\ov c\un e}\big)+D^{\un d}D_{\ov c}F_{\un f}{}^{\ov b}{}_{\ov d}\big(4F^{\un e\un f}{}_{\un g}D^{\ov c}F^{\un g\ov a\ov d}+10G^{\ov c\ov a\un e\ov d\un f}-12\tilde G^{\ov d\ov a\un e\ov c\un f}-4G^{\un e\ov a\ov d\ov c\un f}-4G^{\un f\ov a\ov d\ov c\un e}\big)+D^{\un e}D^{\ov a}F_{\un f\ov c\ov d}\big(-8G^{\ov b\ov d\un d\ov c\un f}-4\tilde G^{\ov c\ov d\un f\ov b\un d}-2G^{\un d\ov c\ov d\ov b\un f}+4G^{\un f\ov c\ov d\ov b\un d}+4G^{\un f\ov b\un d\ov c\ov d}\big)+D_{\un f}D^{\un e}F_{\un g}{}^{\ov a\ov b}\big(2G^{\un d\un f\un g}-3G^{\un f\un d\un g}-2G^{\un f\un g\un d}+G^{\un g\un d\un f}+2G^{\un g\un f\un d}\big)+D_{\un f}D_{\un g}F^{\un e\ov a\ov b}\big(-\tfrac{5}{2}G^{\un d\un f\un g}+3G^{\un f\un d\un g}+G^{\un f\un g\un d}-\tfrac{1}{2}G^{\un g\un d\un f}-G^{\un g\un f\un d}\big)+D_{\un f}D_{\ov c}F^{\un e\ov a}{}_{\ov d}\big(-24G^{\ov c\ov d\un f\ov b\un d}-4\tilde G^{\ov d\ov b\un f\ov c\un d}-12G^{\un d\ov d\ov b\ov c\un f}+4G^{\un f\ov d\ov b\ov c\un d}-12G^{\un d\ov c\un f\ov d\ov b}\big)+F^{\un d\un e}{}_{\un f}\big(D^{\ov b}F_{\un g\ov c\ov d}\{-2D^{\un f}D^{\ov a}F^{\un g\ov c\ov d}+4D^{\un g}D^{\ov a}F^{\un f\ov c\ov d}\}+D_{\un g}F_{\ov c}{}^{\un f}{}_{\un h}\{2D^{\un g}D^{\ov c}F^{\un h\ov a\ov b}-2D^{\un h}D^{\ov c}F^{\un g\ov a\ov b}\}\big)+D^{\un d}D_{\un f}F_{\un g}{}^{\ov a\ov b}\big(G^{\un e\un f\un g}-2G^{\un e\un g\un f}-G^{\un f\un e\un g}+2G^{\un g\un e\un f}\big)+D^{\un d}D_{\un f}F_{\un g}{}^{\ov a}{}_{\ov c}\big(8G^{\un e\ov b\un f\ov c\un g}-16G^{\un e\ov b\un g\ov c\un f}%
-4G^{\un e\ov c\un g\ov b\un f}+4G^{\un g\ov c\un e\ov b\un f}\big)+D^{\un e}D_{\ov c}F_{\un f}{}^{\ov b}{}_{\ov d}\big(-16G^{\ov c\ov a\un d\ov d\un f}+20G^{\ov c\ov d\un d\ov a\un f}+14\tilde G^{\ov d\ov a\un d\ov c\un f}+12G^{\un d\ov c\un f\ov a\ov d}\big)+G_{\ov c}{}^{\ov b\ov a}{}_{\ov d\un f}\big(4D^{\un e}D^{\ov c}F^{\ov d\un d\un f}+4D^{\un e}D^{\ov d}F^{\ov c\un d\un f}-4D^{\un f}D^{\ov c}F^{\ov d\un d\un e}-4D^{\un f}D^{\ov d}F^{\ov c\un d\un e}\big)+G^{\ov b}{}_{\un f\ov c\un g}\big(-D^{\un d}D^{\un e}D^{\un f}F^{\un g\ov a\ov c}+2D^{\un d}D^{\un e}D^{\un g}F^{\un f\ov a\ov c}+2D^{\un d}D^{\un f}D^{\un e}F^{\un g\ov a\ov c}-4D^{\un d}D^{\un f}D^{\un g}F^{\un e\ov a\ov c}\big)+G^{\ov a}{}_{\un f\un g}\big(-D^{\un d}D^{\un e}F^{\ov b\un f\un g}-D^{\un d}D^{\un f}F^{\ov b\un e\un g}-D^{\un f}D^{\un d}F^{\ov b\un e\un g}+2D^{\un f}D^{\un e}F^{\ov b\un d\un g}\big)+D^{\ov a}F_{\un f\ov c\ov d}\big(F^{\ov b\un e}{}_{\un g}\{-D^{\un d}D^{\un f}F^{\un g\ov c\ov d}-D^{\un f}D^{\un d}F^{\un g\ov c\ov d}\}+2F^{\ov b\un d}{}_{\un g}D^{\un f}D^{\un e}F^{\un g\ov c\ov d}\big)+D^{\un e}D_{\ov c}F_{\un f}{}^{\ov a}{}_{\ov d}\big(4G^{\ov c\ov b\un f\ov d\un d}+12G^{\ov c\ov d\un f\ov b\un d}+4G^{\un d\ov c\un f\ov d\ov b}\big)+D_{\un f}D^{\ov a}F^{\un e}{}_{\ov c\ov d}\big(16G^{\ov b\ov d\un d\ov c\un f}+8\tilde G^{\ov c\ov d\un f\ov b\un d}-4G^{\un f\ov c\ov d\ov b\un d}\big)+D_{\un f}D_{\ov c}F^{\un e\ov b}{}_{\ov d}\big(-14G^{\ov c\ov d\un d\ov a\un f}-16\tilde G^{\ov d\ov a\un d\ov c\un f}+8G^{\un f\ov c\un d\ov a\ov d}\big)+G_{\ov c}{}^{\ov a\un e}{}_{\ov d\un f}\big(4D^{\ov c}D^{\un d}F^{\un f\ov b\ov d}-8D^{\ov c}D^{\un f}F^{\un d\ov b\ov d}-24D^{\un f}D^{\ov c}F^{\un d\ov b\ov d}\big)+G_{\ov c}{}^{\ov a}{}_{\un f}{}^{\ov b}{}_{\un g}\big(-4D^{\un d}D^{\ov c}F^{\un e\un f\un g}%
-2D^{\un d}D^{\un e}F^{\ov c\un f\un g}-4D^{\un d}D^{\un g}F^{\ov c\un e\un f}\big)+G_{\ov c\un f}{}^{\un e}{}_{\un g}\big(4D^{\un d}D^{\un f}D^{\ov c}F^{\un g\ov a\ov b}-2D^{\un d}D^{\un g}D^{\ov c}F^{\un f\ov a\ov b}-2D^{\un g}D^{\un f}D^{\ov c}F^{\un d\ov a\ov b}\big)+G^{\un d\ov b}{}_{\un f\ov c\un g}\big(-2D^{\un e}D^{\un f}F^{\un g\ov a\ov c}+4D^{\un e}D^{\un g}F^{\un f\ov a\ov c}+2D^{\un f}D^{\un e}F^{\un g\ov a\ov c}\big)+D^{\ov a}D_{\ov c}F^{\un d}{}_{\ov d\ov e}\big(-2G^{\ov b\ov d\ov e\ov c\un e}-2G^{\ov c\ov d\ov e\ov b\un e}\big)+D^{\ov a}D_{\ov c}F^{\un e}{}_{\ov d\ov e}\big(4G^{\ov b\ov d\ov e\ov c\un d}+4G^{\ov c\ov d\ov e\ov b\un d}\big)+D^{\un d}D^{\un e}F_{\un f\ov c\ov d}\big(G^{\ov a\ov c\ov d\ov b\un f}+G^{\ov b\ov c\ov d\ov a\un f}\big)+D^{\un d}D_{\un f}F_{\un g}{}^{\ov b}{}_{\ov c}\big(-G^{\un e\ov c\un g\ov a\un f}-2G^{\un g\ov c\un e\ov a\un f}\big)+D^{\un e}D_{\un f}F_{\un g}{}^{\ov b}{}_{\ov c}\big(-8G^{\un f\ov a\un d\ov c\un g}+16G^{\un g\ov a\un d\ov c\un f}\big)+D_{\un f}D^{\ov b}F^{\un e}{}_{\ov c\ov d}\big(-6G^{\un d\ov a\un f\ov c\ov d}+4G^{\un f\ov a\un d\ov c\ov d}\big)+D_{\un f}D^{\un d}F_{\un g}{}^{\ov b}{}_{\ov c}\big(-4G^{\un f\ov c\un g\ov a\un e}+4G^{\un g\ov c\un f\ov a\un e}\big)+D_{\un f}D_{\un g}F^{\un d\ov a}{}_{\ov c}\big(14G^{\un e\ov b\un f\ov c\un g}-14G^{\un f\ov b\un e\ov c\un g}\big)+D_{\un f}D_{\un g}F^{\un d\un e}{}_{\un h}\big(-4G^{\un f\ov b\un h\ov a\un g}+4G^{\un h\ov b\un f\ov a\un g}\big)+D_{\ov c}D^{\un d}F_{\un f}{}^{\ov a}{}_{\ov d}\big(-6G^{\ov c\ov b\un e\ov d\un f}+8G^{\ov c\ov b\un f\ov d\un e}\big)+D_{\ov c}D_{\un f}F^{\un d\ov a}{}_{\ov d}\big(6G^{\ov c\ov b\un e\ov d\un f}-4G^{\ov c\ov b\un f\ov d\un e}\big)+G^{\ov b}{}_{\ov c\ov d\un f}\big(-2D^{\un d}D^{\un e}D^{\ov d}F^{\un f\ov a\ov c}+4D^{\un d}D^{\un f}D^{\ov d}F^{\un e\ov a\ov c}\big)%
+G_{\ov c\ov d}{}^{\ov b}{}_{\un f}\big(-D^{\un d}D^{\un e}D^{\ov a}F^{\un f\ov c\ov d}+2D^{\un d}D^{\un f}D^{\ov a}F^{\un e\ov c\ov d}\big)+G^{\ov a}{}_{\ov c}{}^{\un d}{}_{\ov d\un f}\big(-2D^{\ov b}D^{\un e}F^{\un f\ov c\ov d}+4D^{\ov b}D^{\un f}F^{\un e\ov c\ov d}\big)+G^{\ov a}{}_{\ov c}{}^{\un e}{}_{\ov d\un f}\big(4D^{\ov b}D^{\un d}F^{\un f\ov c\ov d}-8D^{\ov b}D^{\un f}F^{\un d\ov c\ov d}\big)+G^{\ov a}{}_{\un f\ov c\un g}\big(-3D^{\un d}D^{\un f}D^{\un e}F^{\un g\ov b\ov c}+3D^{\un d}D^{\un f}D^{\un g}F^{\un e\ov b\ov c}\big)+G^{\ov b}{}_{\un f\un g}\big(-D^{\un d}D^{\un e}F^{\ov a\un f\un g}+2D^{\un d}D^{\un f}F^{\ov a\un e\un g}\big)+G_{\ov c\un f}{}^{\un e}\big(-2D^{\un d}D^{\ov c}F^{\un f\ov a\ov b}+2D^{\un f}D^{\ov c}F^{\un d\ov a\ov b}\big)+G^{\un e\ov a}{}_{\un f\ov c\ov d}\big(-2D^{\un d}D^{\ov b}F^{\un f\ov c\ov d}+4D^{\un f}D^{\ov b}F^{\un d\ov c\ov d}\big)+2F^{\ov a\un e}{}_{\un f}D^{\ov b}F_{\un g\ov c\ov d}D^{\un d}D^{\un g}F^{\un f\ov c\ov d}-4D^{\un d}F^{\un e}{}_{\un f\un g}D_{\ov c}F^{\un f\ov a}{}_{\ov d}D^{\ov c}F^{\un g\ov b\ov d}+4D_{\ov c}F_{\un f}{}^{\ov a\ov b}D_{\ov d}F^{\un f\ov c}{}_{\ov e}D^{\ov d}F^{\ov e\un d\un e}+2D^{\un d}D^{\un e}F_{\ov c\un f\un g}G^{\ov c\ov b\un g\ov a\un f}+6D^{\un e}D^{\ov b}F_{\un f\ov c\ov d}G^{\un d\ov a\un f\ov c\ov d}+6D_{\un f}D^{\un d}F_{\un g}{}^{\ov a}{}_{\ov c}G^{\un f\ov b\un e\ov c\un g}-4D_{\un f}D^{\un e}F_{\un g}{}^{\ov a}{}_{\ov c}G^{\un f\ov c\ov b\un g\un d}+24D_{\un f}D_{\ov c}F^{\un d\ov b}{}_{\ov d}\tilde G^{\ov d\ov a\un e\ov c\un f}-2D_{\ov c}D^{\ov a}F^{\un d}{}_{\ov d\ov e}G^{\ov c\ov d\ov e\ov b\un e}+4D_{\ov c}D^{\ov a}F^{\un e}{}_{\ov d\ov e}G^{\ov c\ov d\ov e\ov b\un d}-D^{\un d}D_{\un f}D^{\ov b}F^{\un e}{}_{\ov c\ov d}G^{\ov c\ov d\ov a\un f}-2D^{\un d}D_{\un f}D_{\ov c}F^{\un e\ov b}{}_{\ov d}G^{\ov a\ov d\ov c\un f}\big]$\allowbreak\ 
$+D_{\ov a}F_{\un d\ov b\ov c}\big[F_{\ov d\un e\un f}\big(D^{\un f}F^{\ov d\un d}{}_{\un g}\{8G^{\ov a\ov c\un g\ov b\un e}+2G^{\un g\ov b\ov c\ov a\un e}+2G^{\un g\ov a\un e\ov b\ov c}\}+D_{\un g}F^{\ov d\un d\un f}\{-2G^{\un g\ov b\ov c\ov a\un e}-2G^{\un g\ov a\un e\ov b\ov c}\}+D^{\un d}D_{\ov e}F^{\un e\ov b\ov c}\{2G^{\ov a\ov d\ov e\un f}+2G^{\ov a\ov e\ov d\un f}\}+G^{\ov d\ov b}{}_{\un g}{}^{\ov c\un e}\{12D^{\un d}F^{\ov a\un f\un g}-8D^{\un f}F^{\ov a\un d\un g}\}-4D^{\ov a}F^{\ov d\un d}{}_{\un g}G^{\un f\ov b\un g\ov c\un e}+4D^{\ov a}F^{\ov d\un f}{}_{\un g}G^{\un d\ov b\un g\ov c\un e}+8D^{\ov a}F^{\un d\ov b}{}_{\ov e}G^{\ov d\ov c\un f\ov e\un e}-2D^{\ov a}F^{\un f\ov c\ov d}G^{\ov b\un d\un e}+4D^{\ov d}F^{\ov a\un d}{}_{\un g}G^{\un f\ov c\un g\ov b\un e}-4D^{\ov d}F^{\ov a\un f}{}_{\un g}G^{\un d\ov c\un g\ov b\un e}+D^{\ov d}F^{\un f\ov b\ov c}G^{\ov a\un d\un e}+8D^{\ov d}F^{\un f\ov c}{}_{\ov e}\tilde G^{\ov b\ov e\un e\ov a\un d}-8D^{\un d}F^{\ov d\un f}{}_{\un g}G^{\ov a\ov c\un g\ov b\un e}+2D_{\ov e}F^{\un d\ov b\ov c}G^{\ov d\ov a\un f\ov e\un e}+4D_{\un g}D^{\ov a}F^{\un e\ov b\ov c}G^{\ov d\un f\un d\un g}\big)+F^{\ov a}{}_{\un e\un f}\big(G^{\un e}{}_{\un g}\{\tfrac{1}{2}D^{\un d}D^{\un f}F^{\un g\ov b\ov c}-D^{\un d}D^{\un g}F^{\un f\ov b\ov c}-\tfrac{1}{2}D^{\un f}D^{\un d}F^{\un g\ov b\ov c}+D^{\un f}D^{\un g}F^{\un d\ov b\ov c}\}+D^{\un f}F_{\ov d}{}^{\un d}{}_{\un g}\{4\tilde G^{\ov b\ov c\un e\ov d\un g}+2G^{\un g\ov b\ov c\ov d\un e}+2G^{\un g\ov d\un e\ov b\ov c}\}+D_{\un g}F_{\ov d}{}^{\un d\un f}\{-4\tilde G^{\ov b\ov c\un e\ov d\un g}-2G^{\un g\ov b\ov c\ov d\un e}-2G^{\un g\ov d\un e\ov b\ov c}\}+D_{\un g}F^{\un d\un f}{}_{\un h}\{-4G^{\un g\ov b\un h\ov c\un e}+4G^{\un h\ov b\un g\ov c\un e}\}+D_{\un g}D_{\ov d}F^{\un e\ov b\ov c}\{2G^{\ov d\un f\un d\un g}%
-4G^{\ov d\un g\un d\un f}\}-4D^{\un d}D_{\ov d}F^{\un e\ov c}{}_{\ov e}G^{\ov b\ov e\ov d\un f}-2D^{\un f}D^{\ov b}F^{\un d}{}_{\ov d\ov e}G^{\ov d\ov e\ov c\un e}\big)+G_{\ov d}{}^{\ov b\ov c}{}_{\ov e\un e}\big(-2G^{\ov d\ov a\un d\ov e\un e}-2G^{\ov d\ov e\un e\ov a\un d}+4G^{\ov e\ov a\un e\ov d\un d}-2G^{\ov e\ov d\un e\ov a\un d}-2\tilde G^{\ov a\ov d\un d\ov e\un e}+4\tilde G^{\ov a\ov e\un e\ov d\un d}+2G^{\un d\ov a\ov d\ov e\un e}+2G^{\un d\ov a\ov e\ov d\un e}-2G^{\un e\ov d\ov a\ov e\un d}-2G^{\un e\ov e\ov a\ov d\un d}+2G^{\un d\ov d\un e\ov a\ov e}+2G^{\un d\ov e\un e\ov a\ov d}-6G^{\un e\ov d\un d\ov a\ov e}-6G^{\un e\ov e\un d\ov a\ov d}\big)+G_{\un e\ov d\un f}{}^{\ov b\ov c}\big(-4G^{\un e\ov d\ov a\un f\un d}+2G^{\un f\ov d\ov a\un e\un d}+2G^{\un d\ov a\un e\ov d\un f}-4G^{\un d\ov a\un f\ov d\un e}+4G^{\un d\ov d\un e\ov a\un f}-2G^{\un d\ov d\un f\ov a\un e}-4G^{\un e\ov a\un f\ov d\un d}-4G^{\un e\ov d\un d\ov a\un f}+2G^{\un e\ov d\un f\ov a\un d}+2G^{\un f\ov a\un d\ov d\un e}+4G^{\un f\ov a\un e\ov d\un d}+4G^{\un f\ov d\un d\ov a\un e}-2G^{\un f\ov d\un e\ov a\un d}\big)+G_{\un e}{}^{\ov b\ov c}{}_{\ov d\un f}\big(-4G^{\un e\ov d\ov a\un f\un d}+2G^{\un f\ov d\ov a\un e\un d}+2G^{\un d\ov a\un e\ov d\un f}-4G^{\un d\ov a\un f\ov d\un e}+4G^{\un d\ov d\un e\ov a\un f}-2G^{\un d\ov d\un f\ov a\un e}-4G^{\un e\ov a\un f\ov d\un d}-4G^{\un e\ov d\un d\ov a\un f}+2G^{\un e\ov d\un f\ov a\un d}+4G^{\un f\ov a\un e\ov d\un d}+4G^{\un f\ov d\un d\ov a\un e}-2G^{\un f\ov d\un e\ov a\un d}\big)+\tilde G^{\ov b\ov c}{}_{\un e\ov d\un f}\big(4G^{\un d\ov a\ov d\un e\un f}-4G^{\un f\ov d\ov a\un e\un d}-4G^{\un d\ov a\un e\ov d\un f}+8G^{\un d\ov a\un f\ov d\un e}+4G^{\un d\ov d\un f\ov a\un e}+2G^{\un e\ov a\un d\ov d\un f}-2G^{\un e\ov d\un f\ov a\un d}%
-4G^{\un f\ov a\un d\ov d\un e}-8G^{\un f\ov d\un d\ov a\un e}+4G^{\un f\ov d\un e\ov a\un d}\big)+D_{\un e}F_{\ov d}{}^{\un d}{}_{\un f}\big(D^{\ov a}F_{\un g}{}^{\ov b\ov c}\{4G^{\ov d\un e\un f\un g}-4G^{\ov d\un f\un e\un g}\}+D_{\ov e}F^{\un e\ov b\ov c}\{-2G^{\ov a\ov e\ov d\un f}-2G^{\ov d\ov e\ov a\un f}\}+D_{\ov e}F^{\un f\ov b\ov c}\{2G^{\ov a\ov e\ov d\un e}+2G^{\ov d\ov e\ov a\un e}\}+G^{\ov b\ov c\ov d}{}_{\un g}\{2D^{\un e}F^{\ov a\un f\un g}-2D^{\un f}F^{\ov a\un e\un g}\}+4D^{\ov d}F_{\un g}{}^{\ov b\ov c}G^{\ov a\un e\un f\un g}\big)+F^{\ov a\un d}{}_{\un e}\big(D_{\ov d}F_{\un f}{}^{\ov c}{}_{\ov e}\{-8G^{\ov d\ov b\un f\ov e\un e}+4G^{\un f\ov b\ov e\ov d\un e}+4G^{\un f\ov d\un e\ov b\ov e}\}+D^{\ov c}F_{\un f\ov d\ov e}\{2G^{\un f\ov d\ov e\ov b\un e}+2G^{\un f\ov b\un e\ov d\ov e}\}-4D^{\ov b}F_{\un f\ov d\ov e}G^{\ov c\ov e\un f\ov d\un e}+2D_{\un f}D^{\ov b}F^{\un e}{}_{\ov d\ov e}G^{\ov d\ov e\ov c\un f}-8D_{\un f}D_{\ov d}F^{\un e\ov c}{}_{\ov e}G^{\ov b\ov e\ov d\un f}\big)+F^{\ov c}{}_{\un e\un f}\big(G^{\ov a}{}_{\un g}{}^{\un e}\{2D^{\un d}F^{\ov b\un f\un g}-2D^{\un f}F^{\ov b\un d\un g}\}+G^{\ov b}{}_{\un g}{}^{\un e}\{4D^{\un d}F^{\ov a\un f\un g}-2D^{\un f}F^{\ov a\un d\un g}\}+G^{\un e}{}_{\un g}\{2D^{\un d}D^{\ov a}F^{\ov b\un f\un g}-2D^{\un f}D^{\ov a}F^{\ov b\un d\un g}\}-2D^{\ov a}F^{\ov b\un d}{}_{\un g}G^{\un f\un g\un e}+2D^{\ov a}F^{\ov b\un f}{}_{\un g}G^{\un d\un g\un e}\big)+G_{\un e}{}^{\ov a}{}_{\un f}{}^{\ov b}{}_{\ov d}\big(12G^{\un e\ov c\ov d\un f\un d}-8G^{\un f\ov c\ov d\un e\un d}-20G^{\un d\ov c\un f\ov d\un e}-12G^{\un e\ov c\un f\ov d\un d}+6G^{\un e\ov d\un f\ov c\un d}+4G^{\un f\ov c\un d\ov d\un e}+12G^{\un f\ov c\un e\ov d\un d}-6G^{\un f\ov d\un e\ov c\un d}\big)+G^{\ov a\ov c}{}_{\un e\ov d\un f}\big(-16G^{\un d\ov b\ov d\un e\un f}%
+12G^{\un f\ov d\ov b\un e\un d}-32G^{\un d\ov b\un f\ov d\un e}-8G^{\un e\ov b\un d\ov d\un f}+6G^{\un e\ov d\un f\ov b\un d}+28G^{\un f\ov d\un d\ov b\un e}-14G^{\un f\ov d\un e\ov b\un d}\big)+D^{\ov c}F_{\un e\ov d\ov e}\big(D^{\ov a}F_{\un f}{}^{\ov d\ov e}\{-2G^{\ov b\un d\un e\un f}+4G^{\ov b\un e\un d\un f}\}+D^{\ov b}F_{\un f}{}^{\ov d\ov e}\{-2G^{\ov a\un d\un e\un f}-4G^{\ov a\un f\un d\un e}\}-4F^{\ov b\un d}{}_{\un f}G^{\ov a\ov d\un e\ov e\un f}+2D^{\un e}F^{\ov a\un d}{}_{\un f}G^{\ov d\ov e\ov b\un f}\big)+G^{\ov a}{}_{\ov d\ov e}{}^{\ov c}{}_{\un e}\big(-8G^{\ov b\ov e\un d\ov d\un e}-2\tilde G^{\ov d\ov e\un e\ov b\un d}-2G^{\un d\ov d\ov e\ov b\un e}+2G^{\un e\ov d\ov e\ov b\un d}-2G^{\un d\ov b\un e\ov d\ov e}+2G^{\un e\ov b\un d\ov d\ov e}\big)+G_{\un e}{}^{\ov c\un d}{}_{\ov d\un f}\big(-16G^{\ov a\ov d\un e\ov b\un f}+8G^{\ov a\ov d\un f\ov b\un e}+10\tilde G^{\ov b\ov d\un e\ov a\un f}-6\tilde G^{\ov b\ov d\un f\ov a\un e}+2G^{\un e\ov b\ov d\ov a\un f}+8G^{\un f\ov b\ov d\ov a\un e}\big)+G^{\ov a}{}_{\un e\un f}\big(-G^{\un d\ov b\ov c\un e\un f}+G^{\un e\ov b\ov c\un d\un f}+2G^{\un d\ov b\un e\ov c\un f}+2G^{\un e\ov c\un d\ov b\un f}-2G^{\un f\ov c\un e\ov b\un d}\big)+G_{\un e}{}^{\ov b\ov c\ov a}{}_{\un f}\big(-\tfrac{3}{2}G^{\un d\un e\un f}+G^{\un d\un f\un e}+G^{\un e\un d\un f}-\tfrac{1}{2}G^{\un f\un d\un e}-G^{\un f\un e\un d}\big)+G_{\un e}{}^{\ov a}{}_{\un f}{}^{\ov b\ov c}\big(-\tfrac{1}{2}G^{\un d\un e\un f}+G^{\un e\un d\un f}+G^{\un e\un f\un d}-\tfrac{1}{2}G^{\un f\un d\un e}-G^{\un f\un e\un d}\big)+D_{\ov d}F_{\un e}{}^{\ov c}{}_{\ov e}\big(-16D^{\ov d}F_{\un f}{}^{\ov b\ov e}G^{\ov a\un f\un d\un e}+4D^{\un e}F^{\ov a\un d}{}_{\un f}G^{\ov b\ov e\ov d\un f}-4D_{\ov f}F^{\un d\ov b\ov e}G^{\ov a\ov d\ov f\un e}-4D_{\ov f}F^{\un e\ov b\ov e}G^{\ov d\ov f\ov a\un d}\big)%
+G^{\ov a\ov c}{}_{\ov d\ov e\un e}\big(8G^{\ov e\ov d\un e\ov b\un d}+8\tilde G^{\ov b\ov d\un d\ov e\un e}-8G^{\un d\ov b\ov d\ov e\un e}-8G^{\un d\ov e\un e\ov b\ov d}\big)+G_{\ov d}{}^{\ov c}{}_{\un e}{}^{\ov b}{}_{\un f}\big(-8G^{\un d\ov a\un f\ov d\un e}-8G^{\un e\ov a\un d\ov d\un f}-16G^{\un e\ov d\un d\ov a\un f}+4G^{\un f\ov a\un d\ov d\un e}\big)+\tilde G^{\ov b}{}_{\ov d\un e}{}^{\ov a}{}_{\un f}\big(-12G^{\un e\ov c\ov d\un f\un d}+4G^{\un e\ov c\un f\ov d\un d}-14G^{\un e\ov d\un f\ov c\un d}\big)+G_{\un e}{}^{\ov b}{}_{\ov d}{}^{\ov a}{}_{\un f}\big(-8G^{\un f\ov c\ov d\un e\un d}+12G^{\un f\ov c\un e\ov d\un d}-6G^{\un f\ov d\un e\ov c\un d}\big)+F_{\un e\un f\un g}\big(-8D^{\ov a}F^{\un f\ov c}{}_{\ov d}G^{\un e\ov b\un d\ov d\un g}+2D_{\ov d}F^{\un f\ov b\ov c}G^{\un e\ov a\un d\ov d\un g}\big)+G^{\ov a}{}_{\ov d}{}^{\ov c}{}_{\ov e\un e}\big(16G^{\ov e\ov b\un e\ov d\un d}-16G^{\un e\ov e\un d\ov b\ov d}\big)+G^{\ov c}{}_{\ov d\ov e}{}^{\ov a}{}_{\un e}\big(2G^{\un e\ov d\ov e\ov b\un d}+2G^{\un e\ov b\un d\ov d\ov e}\big)+G^{\ov c}{}_{\ov d\ov e}{}^{\ov b}{}_{\un e}\big(-8G^{\ov a\ov e\un e\ov d\un d}+2\tilde G^{\ov d\ov e\un e\ov a\un d}\big)+G_{\ov d}{}^{\ov c}{}_{\ov e}{}^{\ov a}{}_{\un e}\big(-4G^{\un d\ov b\ov e\ov d\un e}-4G^{\un d\ov d\un e\ov b\ov e}\big)+G_{\ov d\ov e}{}^{\ov c}{}_{\un e}\big(2F^{\ov b\un d}{}_{\un f}D^{\un e}D^{\ov a}F^{\un f\ov d\ov e}-2F^{\ov b\un e}{}_{\un f}D^{\un d}D^{\ov a}F^{\un f\ov d\ov e}\big)+G^{\ov a}{}_{\ov d\un e}{}^{\ov b}{}_{\un f}\big(16G^{\un e\ov c\ov d\un f\un d}+16G^{\un e\ov d\un f\ov c\un d}\big)+G_{\ov d}{}^{\un d}{}_{\un e}\big(-4G^{\ov a\ov b\ov d\ov c\un e}-2G^{\ov d\ov b\ov c\ov a\un e}\big)-8D^{\ov a}F_{\un e}{}^{\ov c}{}_{\ov d}D_{\ov e}F_{\un f}{}^{\ov b\ov d}G^{\ov e\un f\un d\un e}-4D^{\ov a}F_{\un e\ov d\ov e}D_{\ov f}F^{\un d\ov d\ov e}G^{\ov b\ov f\ov c\un e}%
-2D^{\ov b}F^{\un d}{}_{\ov d\ov e}D_{\ov f}F_{\un e}{}^{\ov d\ov e}G^{\ov a\ov f\ov c\un e}+8G^{\ov b}{}_{\ov d\ov e}{}^{\ov c}{}_{\un e}G^{\ov a\ov d\un d\ov e\un e}-16G_{\ov d\ov e}{}^{\ov c\ov a}{}_{\un e}G^{\un e\ov d\un d\ov b\ov e}-16G^{\ov a\ov b}{}_{\un e\ov d\un f}G^{\un d\ov c\un e\ov d\un f}-12G_{\ov d}{}^{\ov b}{}_{\un e}{}^{\ov c}{}_{\un f}G^{\un e\ov d\ov a\un d\un f}\big]$\allowbreak\ 
$+G_{\un d\ov a\un e\ov b\un f}\big[D_{\ov c}F^{\un e\un f}{}_{\un g}\big(4G^{\ov c\ov b\un g\ov a\un d}+4\tilde G^{\ov a\ov b\un d\ov c\un g}-4\tilde G^{\ov a\ov b\un g\ov c\un d}-4G^{\un d\ov a\ov b\ov c\un g}+4G^{\un g\ov a\ov b\ov c\un d}-4G^{\un d\ov c\un g\ov a\ov b}+4G^{\un g\ov c\un d\ov a\ov b}\big)+D^{\un f}F_{\ov c}{}^{\un e}{}_{\un g}\big(4\tilde G^{\ov b\ov a\un d\ov c\un g}-8\tilde G^{\ov b\ov a\un g\ov c\un d}-4G^{\un d\ov b\ov a\ov c\un g}+4G^{\un g\ov b\ov a\ov c\un d}-4G^{\un d\ov c\un g\ov b\ov a}+4G^{\un g\ov c\un d\ov b\ov a}\big)+D^{\un d}D_{\ov c}F_{\un g}{}^{\ov a\ov b}\big(-8G^{\ov c\un e\un f\un g}+8G^{\ov c\un f\un e\un g}-8G^{\ov c\un g\un e\un f}+12\tilde G^{\ov c\un e\un f\un g}-8\tilde G^{\ov c\un f\un e\un g}-4\tilde G^{\ov c\un g\un e\un f}\big)+D_{\un g}D_{\ov c}F^{\un d\ov a\ov b}\big(12G^{\ov c\un e\un f\un g}-8G^{\ov c\un f\un e\un g}+12G^{\ov c\un g\un e\un f}-4\tilde G^{\ov c\un e\un f\un g}+4\tilde G^{\ov c\un f\un e\un g}+4\tilde G^{\ov c\un g\un e\un f}\big)+F_{\ov c}{}^{\un f}{}_{\un g}\big(F^{\ov c\un g}{}_{\un h}\{2D^{\un d}D^{\un e}F^{\un h\ov a\ov b}-2D^{\un e}D^{\un d}F^{\un h\ov a\ov b}\}+4F^{\ov c\un d}{}_{\un h}D^{\un e}D^{\un g}F^{\un h\ov a\ov b}-4F_{\ov d}{}^{\un d\un g}D^{\ov d}D^{\ov c}F^{\un e\ov a\ov b}\big)+G_{\ov c}{}^{\un d\un e}{}_{\un g}\big(4D^{\ov c}D^{\un f}F^{\un g\ov a\ov b}-2D^{\ov c}D^{\un g}F^{\un f\ov a\ov b}+8D^{\un f}D^{\ov c}F^{\un g\ov a\ov b}-4D^{\un g}D^{\ov c}F^{\un f\ov a\ov b}\big)+G_{\ov c}{}^{\un d\un f}{}_{\un g}\big(4D^{\ov c}D^{\un e}F^{\un g\ov a\ov b}-2D^{\ov c}D^{\un g}F^{\un e\ov a\ov b}+8D^{\un e}D^{\ov c}F^{\un g\ov a\ov b}-6D^{\un g}D^{\ov c}F^{\un e\ov a\ov b}\big)+G_{\ov c\un g}{}^{\un d\un f}\big(4D^{\ov c}D^{\un e}F^{\un g\ov a\ov b}-2D^{\ov c}D^{\un g}F^{\un e\ov a\ov b}+12D^{\un e}D^{\ov c}F^{\un g\ov a\ov b}%
-14D^{\un g}D^{\ov c}F^{\un e\ov a\ov b}\big)+G^{\un e}{}_{\un g}\big(-2D^{\un d}D^{\un f}F^{\un g\ov a\ov b}+D^{\un d}D^{\un g}F^{\un f\ov a\ov b}-\tfrac{1}{2}D^{\un g}D^{\un d}F^{\un f\ov a\ov b}+D^{\un g}D^{\un f}F^{\un d\ov a\ov b}\big)+G^{\un f}{}_{\un g}\big(\tfrac{5}{4}D^{\un d}D^{\un e}F^{\un g\ov a\ov b}-2D^{\un d}D^{\un g}F^{\un e\ov a\ov b}-\tfrac{5}{4}D^{\un e}D^{\un d}F^{\un g\ov a\ov b}+2D^{\un e}D^{\un g}F^{\un d\ov a\ov b}\big)+D^{\un d}F^{\un e}{}_{\un g\un h}\big(4G^{\un f\ov a\un g\ov b\un h}+8G^{\un f\ov b\un h\ov a\un g}-2G^{\un h\ov b\un f\ov a\un g}\big)+D^{\un e}F^{\un d}{}_{\un g\un h}\big(-4G^{\un f\ov a\un g\ov b\un h}-8G^{\un f\ov b\un h\ov a\un g}+2G^{\un h\ov b\un f\ov a\un g}\big)+G^{\ov a}{}_{\ov c\ov d}{}^{\un d}\big(2D^{\ov d}D^{\un e}F^{\un f\ov b\ov c}-4D^{\ov d}D^{\un f}F^{\un e\ov b\ov c}-8D^{\un f}D^{\ov d}F^{\un e\ov b\ov c}\big)+G^{\un e\ov a}{}_{\un g}{}^{\ov b}{}_{\un h}\big(-12D^{\un d}F^{\un f\un g\un h}-4D^{\un f}F^{\un d\un g\un h}-16D^{\un g}F^{\un d\un f\un h}\big)+G^{\un d}{}_{\un g}\big(\tfrac{3}{2}D^{\un e}D^{\un g}F^{\un f\ov a\ov b}+D^{\un f}D^{\un e}F^{\un g\ov a\ov b}-2D^{\un f}D^{\un g}F^{\un e\ov a\ov b}\big)+G_{\ov c\ov d}{}^{\ov a\un d}\big(2D^{\un e}D^{\ov b}F^{\un f\ov c\ov d}-4D^{\un f}D^{\ov b}F^{\un e\ov c\ov d}\big)+G_{\ov c\ov d}{}^{\ov a\un f}\big(-4D^{\un d}D^{\ov b}F^{\un e\ov c\ov d}+4D^{\un e}D^{\ov b}F^{\un d\ov c\ov d}\big)+G_{\ov c\ov d}{}^{\ov b\un e}\big(-4D^{\un d}D^{\ov a}F^{\un f\ov c\ov d}+4D^{\un f}D^{\ov a}F^{\un d\ov c\ov d}\big)+G_{\ov c\ov d}{}^{\ov b\un f}\big(2D^{\un d}D^{\ov a}F^{\un e\ov c\ov d}-2D^{\un e}D^{\ov a}F^{\un d\ov c\ov d}\big)+G^{\un d\ov a}{}_{\un g}{}^{\ov b}{}_{\un h}\big(4D^{\un f}F^{\un e\un g\un h}+8D^{\un g}F^{\un e\un f\un h}\big)+12D^{\un d}F^{\un f}{}_{\un g\un h}G^{\un g\ov a\un e\ov b\un h}%
+4D^{\un f}F^{\un d}{}_{\un g\un h}G^{\un e\ov b\un g\ov a\un h}-4D_{\ov c}F^{\un d\un f}{}_{\un g}G^{\ov c\ov a\un e\ov b\un g}+4D^{\un e}D^{\ov a}F^{\un f}{}_{\ov c\ov d}G^{\ov c\ov d\ov b\un d}+8D^{\un e}D_{\ov c}F^{\un f\ov a}{}_{\ov d}G^{\ov b\ov d\ov c\un d}+4D^{\un e}D_{\ov c}F_{\un g}{}^{\ov a\ov b}\tilde G^{\ov c\un f\un d\un g}+2D^{\un f}D^{\ov b}F^{\un d}{}_{\ov c\ov d}G^{\ov c\ov d\ov a\un e}\big]$\allowbreak\ 
$+G_{\ov a\ov b\ov c\un d}\big[D_{\un e}D^{\ov c}F_{\un f}{}^{\ov a\ov b}\big(F_{\ov d}{}^{\un f}{}_{\un g}\{-2D^{\un e}F^{\ov d\un d\un g}+2D^{\un g}F^{\ov d\un d\un e}\}-\tfrac{1}{2}G^{\un d\un e\un f}+G^{\un e\un f\un d}-\tfrac{1}{2}G^{\un f\un d\un e}-G^{\un f\un e\un d}\big)+D_{\un e}D^{\un d}F_{\un f}{}^{\ov c}{}_{\ov d}\big(\tilde G^{\ov a\ov b\un e\ov d\un f}-2\tilde G^{\ov a\ov b\un f\ov d\un e}-2G^{\un e\ov a\ov b\ov d\un f}+2G^{\un f\ov a\ov b\ov d\un e}-2G^{\un e\ov d\un f\ov a\ov b}+2G^{\un f\ov d\un e\ov a\ov b}\big)+D_{\ov d}D_{\ov e}F_{\un e}{}^{\ov a\ov b}\big(-2G^{\ov d\ov c\un d\ov e\un e}-2G^{\ov d\ov e\un e\ov c\un d}-2\tilde G^{\ov c\ov e\un d\ov d\un e}+2G^{\un d\ov c\ov e\ov d\un e}+2G^{\un d\ov d\un e\ov c\ov e}-4G^{\un e\ov d\un d\ov c\ov e}\big)+D_{\un e}D^{\un d}F_{\un f}{}^{\ov a}{}_{\ov d}\big(-2G^{\ov c\ov b\un e\ov d\un f}+4G^{\ov c\ov b\un f\ov d\un e}+4G^{\un f\ov d\ov b\ov c\un e}-4G^{\un e\ov c\un f\ov d\ov b}+4G^{\un f\ov c\un e\ov d\ov b}\big)+D_{\un e}D_{\un f}F^{\un d\ov c}{}_{\ov d}\big(\tilde G^{\ov a\ov b\un f\ov d\un e}+G^{\un e\ov a\ov b\ov d\un f}-G^{\un f\ov a\ov b\ov d\un e}+G^{\un e\ov d\un f\ov a\ov b}-G^{\un f\ov d\un e\ov a\ov b}\big)+D_{\un e}D_{\ov d}F_{\un f}{}^{\ov a\ov b}\big(F^{\ov c\un f}{}_{\un g}\{-2D^{\un e}F^{\ov d\un d\un g}+2D^{\un g}F^{\ov d\un d\un e}\}-4G^{\un e\ov d\ov c\un f\un d}+2G^{\un f\ov d\ov c\un e\un d}\big)+G_{\ov d}{}^{\ov a\ov b}{}_{\ov e\un e}\big(2D^{\un d}D^{\ov d}F^{\un e\ov c\ov e}+2D^{\un d}D^{\ov e}F^{\un e\ov c\ov d}-2D^{\un e}D^{\ov d}F^{\un d\ov c\ov e}-2D^{\un e}D^{\ov e}F^{\un d\ov c\ov d}\big)+G^{\ov c}{}_{\un e\un f}\big(-\tfrac{1}{2}D^{\un d}D^{\un e}F^{\un f\ov a\ov b}+D^{\un d}D^{\un f}F^{\un e\ov a\ov b}+\tfrac{1}{2}D^{\un e}D^{\un d}F^{\un f\ov a\ov b}-D^{\un e}D^{\un f}F^{\un d\ov a\ov b}\big)%
+D_{\ov d}D^{\ov c}F_{\un e}{}^{\ov b}{}_{\ov e}\big(-4G^{\un d\ov a\ov e\ov d\un e}-4G^{\un d\ov d\un e\ov a\ov e}+8G^{\un e\ov d\un d\ov a\ov e}\big)+D^{\ov b}D^{\ov c}F_{\un e\ov d\ov e}\big(8G^{\ov a\ov d\un e\ov e\un d}+4G^{\ov a\ov e\un d\ov d\un e}\big)+D^{\ov c}D^{\ov b}F_{\un e\ov d\ov e}\big(-2G^{\un d\ov d\ov e\ov a\un e}-2G^{\un d\ov a\un e\ov d\ov e}\big)+D^{\ov c}D_{\ov d}F_{\un e}{}^{\ov b}{}_{\ov e}\big(-4G^{\un d\ov a\ov e\ov d\un e}-4G^{\un d\ov d\un e\ov a\ov e}\big)+D^{\un d}D_{\un e}F_{\un f}{}^{\ov a}{}_{\ov d}\big(-4G^{\ov c\ov b\un e\ov d\un f}+8G^{\ov c\ov b\un f\ov d\un e}\big)+D^{\un d}D_{\un e}F_{\un f}{}^{\ov c}{}_{\ov d}\big(\tilde G^{\ov a\ov b\un e\ov d\un f}-2\tilde G^{\ov a\ov b\un f\ov d\un e}\big)+D_{\un e}D_{\ov d}D^{\ov c}F_{\un f}{}^{\ov a\ov b}\big(2G^{\ov d\un e\un d\un f}-2G^{\ov d\un f\un d\un e}\big)+G^{\ov b}{}_{\ov d\ov e\un e}\big(-4D^{\un d}D^{\ov c}D^{\ov e}F^{\un e\ov a\ov d}+4D^{\un e}D^{\ov c}D^{\ov e}F^{\un d\ov a\ov d}\big)+G_{\ov d\ov e}{}^{\ov b}{}_{\un e}\big(-2D^{\un d}D^{\ov c}D^{\ov a}F^{\un e\ov d\ov e}+2D^{\un e}D^{\ov c}D^{\ov a}F^{\un d\ov d\ov e}\big)+G^{\ov b}{}_{\un e\un f}\big(-2D^{\un d}D^{\ov c}F^{\ov a\un e\un f}+2D^{\un e}D^{\ov c}F^{\ov a\un d\un f}\big)-2D^{\un d}D^{\ov a}F_{\un e\ov d\ov e}G^{\ov c\ov d\ov e\ov b\un e}+2D^{\un d}D^{\ov c}F_{\un e\ov d\ov e}G^{\ov b\ov d\ov e\ov a\un e}-8D^{\un d}D_{\ov d}F_{\un e}{}^{\ov a}{}_{\ov e}G^{\ov c\ov b\ov e\ov d\un e}-2D_{\un e}D^{\ov a}F^{\un d}{}_{\ov d\ov e}G^{\ov b\ov d\ov e\ov c\un e}\big]$\allowbreak\ 
$+G_{\ov a\ov b\un d\ov c\un e}\big[D^{\ov a}F_{\ov d}{}^{\un e}{}_{\un f}\big(-8G^{\ov d\ov b\un f\ov c\un d}+4\tilde G^{\ov b\ov c\un d\ov d\un f}-8\tilde G^{\ov b\ov c\un f\ov d\un d}-4G^{\un d\ov b\ov c\ov d\un f}-4G^{\un d\ov d\un f\ov b\ov c}+8G^{\un f\ov d\un d\ov b\ov c}\big)+D_{\un f}F^{\un d\un e}{}_{\un g}\big(4\tilde G^{\ov b\ov c\un f\ov a\un g}-8G^{\un f\ov b\ov c\ov a\un g}+8G^{\un g\ov b\ov c\ov a\un f}-8G^{\un f\ov a\un g\ov b\ov c}+8G^{\un g\ov a\un f\ov b\ov c}\big)+D_{\ov d}F^{\ov a\un e}{}_{\un f}\big(4\tilde G^{\ov b\ov c\un d\ov d\un f}+8\tilde G^{\ov c\ov b\un f\ov d\un d}-4G^{\un d\ov b\ov c\ov d\un f}-4G^{\un d\ov d\un f\ov b\ov c}+8G^{\un f\ov d\un d\ov b\ov c}\big)+G^{\ov a}{}_{\un f}{}^{\un e}{}_{\un g}\big(4D^{\un d}D^{\un f}F^{\un g\ov b\ov c}-4D^{\un d}D^{\un g}F^{\un f\ov b\ov c}+8D^{\un f}D^{\un d}F^{\un g\ov b\ov c}-8D^{\un g}D^{\un d}F^{\un f\ov b\ov c}+4D^{\un g}D^{\un f}F^{\un d\ov b\ov c}\big)+F_{\ov d\un f\un g}\big(F^{\ov a\un e\un f}\{4D^{\un d}D^{\ov d}F^{\un g\ov b\ov c}-4D^{\un g}D^{\ov d}F^{\un d\ov b\ov c}\}+8F^{\ov d\un e\un g}D^{\un d}D^{\ov a}F^{\un f\ov b\ov c}\big)+D^{\ov a}D_{\ov d}F_{\un f}{}^{\ov b\ov c}\big(8G^{\ov d\un d\un e\un f}-8G^{\ov d\un e\un d\un f}+8G^{\ov d\un f\un d\un e}\big)+D_{\ov d}D^{\ov a}F_{\un f}{}^{\ov b\ov c}\big(8G^{\ov d\un d\un e\un f}-8G^{\ov d\un e\un d\un f}+8G^{\ov d\un f\un d\un e}\big)+G^{\ov a}{}_{\un f}{}^{\un d}{}_{\un g}\big(-4D^{\un e}D^{\un f}F^{\un g\ov b\ov c}-8D^{\un f}D^{\un e}F^{\un g\ov b\ov c}+2D^{\un f}D^{\un g}F^{\un e\ov b\ov c}\big)+D^{\ov a}F_{\ov d}{}^{\un d}{}_{\un f}\big(8G^{\ov d\ov b\un e\ov c\un f}-4G^{\ov d\ov c\un e\ov b\un f}\big)+D^{\un e}F_{\ov d}{}^{\un d}{}_{\un f}\big(8G^{\ov a\ov c\ov b\ov d\un f}+8G^{\ov d\ov c\ov b\ov a\un f}\big)+G^{\un d}{}_{\un f}\big(2D^{\un e}D^{\ov a}F^{\un f\ov b\ov c}%
-D^{\un f}D^{\ov a}F^{\un e\ov b\ov c}\big)+G^{\un e}{}_{\un f}\big(-2D^{\un d}D^{\ov a}F^{\un f\ov b\ov c}+D^{\un f}D^{\ov a}F^{\un d\ov b\ov c}\big)-4F^{\ov a}{}_{\un f\un g}F_{\ov d}{}^{\un e\un f}D^{\un g}D^{\ov d}F^{\un d\ov b\ov c}-2D^{\ov a}F^{\ov b\un d}{}_{\un f}G^{\ov c\un e\un f}+4D^{\ov a}F^{\ov b\un e}{}_{\un f}G^{\ov c\un d\un f}+4D^{\ov a}F^{\ov c\un d}{}_{\un f}G^{\ov b\un e\un f}-2D^{\ov a}F^{\ov c\un e}{}_{\un f}G^{\ov b\un d\un f}-4D_{\ov d}F^{\ov a\un d}{}_{\un f}G^{\ov d\ov c\un e\ov b\un f}\big]$\allowbreak\ 
$+G_{\ov a\un d\un e\un f}\big[G_{\ov b\un g}{}^{\un e}\big(D^{\un d}D^{\un f}F^{\un g\ov a\ov b}-2D^{\un d}D^{\un g}F^{\un f\ov a\ov b}+D^{\un f}D^{\un g}F^{\un d\ov a\ov b}-2D^{\un g}D^{\un d}F^{\un f\ov a\ov b}+D^{\un g}D^{\un f}F^{\un d\ov a\ov b}\big)+D^{\ov a}D_{\ov b}F^{\un f}{}_{\ov c\ov d}\big(4\tilde G^{\ov c\ov d\un d\ov b\un e}-4\tilde G^{\ov c\ov d\un e\ov b\un d}-2G^{\un d\ov c\ov d\ov b\un e}-2G^{\un d\ov b\un e\ov c\ov d}\big)+G_{\ov b}{}^{\un e}{}_{\un g}\big(2D^{\un d}D^{\ov a}F^{\ov b\un f\un g}+2D^{\un d}D^{\ov b}F^{\ov a\un f\un g}-2D^{\un f}D^{\ov a}F^{\ov b\un d\un g}-2D^{\un f}D^{\ov b}F^{\ov a\un d\un g}\big)+G_{\un g}{}^{\un e}{}_{\un h}\big(2D^{\un f}D^{\un d}F^{\ov a\un g\un h}-D^{\un f}D^{\un g}F^{\ov a\un d\un h}-2D^{\un g}D^{\un d}F^{\ov a\un f\un h}+D^{\un g}D^{\un f}F^{\ov a\un d\un h}\big)+D^{\un d}D_{\ov b}F^{\un e}{}_{\ov c\ov d}\big(-4G^{\ov a\ov c\ov d\ov b\un f}-4G^{\ov b\ov c\ov d\ov a\un f}\big)+D_{\un g}D^{\un d}F^{\un e}{}_{\ov b\ov c}\big(-2G^{\un f\ov a\un g\ov b\ov c}+2G^{\un g\ov a\un f\ov b\ov c}\big)-4D^{\ov a}D_{\ov b}F^{\un d}{}_{\ov c\ov d}\tilde G^{\ov c\ov d\un f\ov b\un e}-4D_{\ov b}D^{\ov a}F^{\un f}{}_{\ov c\ov d}\tilde G^{\ov c\ov d\un e\ov b\un d}\big]$\allowbreak\ 
$+D_{\un d}D_{\ov a}F_{\un e\ov b\ov c}\big[F_{\ov d}{}^{\un e}{}_{\un f}\big(F^{\ov d\un f}{}_{\un g}\{4\tilde G^{\ov b\ov c\un g\ov a\un d}+2G^{\un d\ov b\ov c\ov a\un g}+2G^{\un d\ov a\un g\ov b\ov c}\}+F^{\ov a\un d}{}_{\un g}\{-2G^{\un f\ov b\ov c\ov d\un g}-2G^{\un f\ov d\un g\ov b\ov c}\}+F^{\ov a\un f}{}_{\un g}\{2G^{\un d\ov b\ov c\ov d\un g}+2G^{\un d\ov d\un g\ov b\ov c}\}+F^{\ov d\un d}{}_{\un g}\{-2G^{\un f\ov b\ov c\ov a\un g}-2G^{\un f\ov a\un g\ov b\ov c}\}\big)+G^{\un e}{}_{\un f}\big(-\tilde G^{\ov b\ov c\un d\ov a\un f}+\tilde G^{\ov b\ov c\un f\ov a\un d}-\tfrac{1}{2}G^{\un f\ov b\ov c\ov a\un d}+G^{\un d\ov a\un f\ov b\ov c}-\tfrac{1}{2}G^{\un f\ov a\un d\ov b\ov c}\big)+G^{\un d}{}_{\un f}\big(\tfrac{1}{2}\tilde G^{\ov b\ov c\un e\ov a\un f}-\tfrac{1}{2}\tilde G^{\ov b\ov c\un f\ov a\un e}-\tfrac{1}{2}G^{\un e\ov b\ov c\ov a\un f}-\tfrac{1}{2}G^{\un e\ov a\un f\ov b\ov c}\big)+F^{\ov c}{}_{\un f\un g}\big(2F^{\ov a\un d\un g}G^{\ov b\un e\un f}-2F^{\ov a\un e\un g}G^{\ov b\un d\un f}\big)\big]$\allowbreak\ 
$+G_{\ov a\un d\un e}\big[D_{\ov b}F_{\ov c}{}^{\un e}{}_{\un f}\big(2\tilde G^{\ov a\ov c\un d\ov b\un f}-4\tilde G^{\ov a\ov c\un f\ov b\un d}-2G^{\un d\ov a\ov c\ov b\un f}+2G^{\un f\ov b\ov a\ov c\un d}-2G^{\un d\ov b\un f\ov a\ov c}+4G^{\un f\ov b\un d\ov a\ov c}+2G^{\un f\ov c\un d\ov a\ov b}\big)+F^{\ov a\un e}{}_{\un f}D_{\un g}F_{\ov b}{}^{\un d}{}_{\un h}\{2D^{\un g}F^{\ov b\un f\un h}-2D^{\un h}F^{\ov b\un f\un g}\}-D^{\un d}F^{\un e}{}_{\un f\un g}G^{\ov a\un f\un g}\big]$\allowbreak\ 
$+D_{\un d}F_{\un e\un f\un g}\big[\tilde G_{\ov a\ov b}{}^{\un g}{}_{\ov c}{}^{\un f}\big(2G^{\un d\ov c\un e\ov a\ov b}-2G^{\un e\ov c\un d\ov a\ov b}\big)+G^{\un d}{}_{\un h}{}^{\un f}\big(-G^{\un e\un h\un g}+G^{\un h\un e\un g}\big)-G^{\un e}{}_{\un h}{}^{\un f}G^{\un h\un d\un g}\big]$\allowbreak\ 
$+D_{\un d}D_{\un e}F_{\un f\ov a\ov b}\big[G^{\un e}{}_{\un g}\big(G^{\un d\ov a\ov b\un f\un g}-G^{\un f\ov a\ov b\un d\un g}\big)+G^{\un f}{}_{\un g}\big(-\tfrac{1}{2}G^{\un d\ov a\ov b\un e\un g}+\tfrac{1}{2}G^{\un e\ov a\ov b\un d\un g}\big)\big]$\allowbreak\ 
$-4D_{\un d}F_{\ov a\un e\un f}G_{\ov b\ov c\ov d}{}^{\ov a\un f}\tilde G^{\ov c\ov d\un e\ov b\un d}$
\end{flushleft}

\medskip\noindent\textit{Terms with 6 fluxes and 2 derivatives (1759 terms).}\nopagebreak
\begin{flushleft}\scriptsize
$G_{\ov a\un d\ov b\un e}\big[F_{\ov c}{}^{\un e}{}_{\un f}\big(F_{\un g}{}^{\ov b}{}_{\ov d}\{F^{\un d\ov a}{}_{\ov e}\big[2D^{\ov c}D^{\un f}F^{\un g\ov d\ov e}-4D^{\ov c}D^{\un g}F^{\un f\ov d\ov e}+6D^{\un f}D^{\ov c}F^{\un g\ov d\ov e}-12D^{\un g}D^{\ov c}F^{\un f\ov d\ov e}\big]+F^{\ov c\un f}{}_{\un h}\big[8D^{\un d}D^{\un g}F^{\un h\ov a\ov d}-2D^{\un d}D^{\un h}F^{\un g\ov a\ov d}\big]+F^{\un f\ov c}{}_{\ov e}\big[-2D^{\ov e}D^{\un g}F^{\un d\ov a\ov d}-4D^{\un d}D^{\ov e}F^{\un g\ov a\ov d}\big]+D^{\un d}F^{\ov c\un f}{}_{\un h}\big[12D^{\un g}F^{\un h\ov a\ov d}-2D^{\un h}F^{\un g\ov a\ov d}\big]+4D^{\ov c}F^{\un d\ov a}{}_{\ov e}D^{\un f}F^{\un g\ov d\ov e}-12D^{\ov c}F^{\un f\ov a}{}_{\ov e}D^{\un d}F^{\un g\ov d\ov e}\}+D_{\ov d}F_{\un g}{}^{\ov a\ov b}\{F^{\un f\ov c}{}_{\ov e}\big[-4D^{\ov d}F^{\ov e\un d\un g}-4D^{\ov e}F^{\ov d\un d\un g}\big]+F^{\un g\ov d}{}_{\ov e}\big[4D^{\ov c}F^{\ov e\un d\un f}+4D^{\ov e}F^{\ov c\un d\un f}\big]+8G^{\un g\ov d\ov c\un d\un f}-4G^{\un d\ov c\un f\ov d\un g}+4G^{\un d\ov d\un g\ov c\un f}+8G^{\un f\ov c\un d\ov d\un g}-16G^{\un f\ov c\un g\ov d\un d}-8G^{\un g\ov d\un d\ov c\un f}+16G^{\un g\ov d\un f\ov c\un d}\}+F_{\un g}{}^{\ov a}{}_{\ov d}\{F^{\ov c\un f}{}_{\un h}\big[-6D^{\un d}D^{\un g}F^{\un h\ov b\ov d}+2D^{\un d}D^{\un h}F^{\un g\ov b\ov d}\big]+F^{\un f\ov c}{}_{\ov e}\big[-2D^{\ov e}D^{\un d}F^{\un g\ov b\ov d}+4D^{\ov e}D^{\un g}F^{\un d\ov b\ov d}\big]+D^{\un d}F^{\ov c\un f}{}_{\un h}\big[-8D^{\un g}F^{\un h\ov b\ov d}+2D^{\un h}F^{\un g\ov b\ov d}\big]-8D^{\ov c}F^{\un d\ov b}{}_{\ov e}D^{\un f}F^{\un g\ov d\ov e}+4D^{\ov c}F^{\un f\ov b}{}_{\ov e}D^{\un d}F^{\un g\ov d\ov e}+12D^{\ov c}F^{\un g\ov d}{}_{\ov e}D^{\un f}F^{\un d\ov b\ov e}\}+D_{\un g}F^{\un d\ov a}{}_{\ov d}\{20G^{\ov c\ov b\un f\ov d\un g}%
+20\tilde G^{\ov d\ov b\un g\ov c\un f}+14G^{\un f\ov d\ov b\ov c\un g}-12G^{\un g\ov d\ov b\ov c\un f}+18G^{\un f\ov c\un g\ov d\ov b}-12G^{\un g\ov c\un f\ov d\ov b}\}+D_{\un g}F^{\un f\ov c}{}_{\ov d}\{16G^{\ov d\ov b\un g\ov a\un d}+12\tilde G^{\ov a\ov b\un d\ov d\un g}-16G^{\un d\ov a\ov b\ov d\un g}+8G^{\un g\ov a\ov b\ov d\un d}-12G^{\un d\ov d\un g\ov a\ov b}+8G^{\un g\ov d\un d\ov a\ov b}\}+F_{\ov d}{}^{\un f}{}_{\un g}\{-4F^{\ov c\un g}{}_{\un h}D^{\un d}D^{\ov d}F^{\un h\ov a\ov b}-4F^{\ov d\un g}{}_{\un h}D^{\un d}D^{\ov c}F^{\un h\ov a\ov b}+4F^{\un d\ov a}{}_{\ov e}D^{\ov d}D^{\ov c}F^{\un g\ov b\ov e}-4F^{\un d\ov b}{}_{\ov e}D^{\ov d}D^{\ov c}F^{\un g\ov a\ov e}+4F^{\un g\ov d}{}_{\ov e}D^{\ov e}D^{\ov c}F^{\un d\ov a\ov b}\}+D^{\un d}F_{\un g}{}^{\ov a}{}_{\ov d}\{2F^{\ov c\un f}{}_{\un h}D^{\un h}F^{\un g\ov b\ov d}-20G^{\ov c\ov b\un f\ov d\un g}+28G^{\ov c\ov d\un f\ov b\un g}-2G^{\ov c\ov d\un g\ov b\un f}+18\tilde G^{\ov b\ov d\un g\ov c\un f}\}+D^{\un d}F_{\un g}{}^{\ov b}{}_{\ov d}\{-2F^{\ov c\un f}{}_{\un h}D^{\un h}F^{\un g\ov a\ov d}+12G^{\ov c\ov a\un f\ov d\un g}-4G^{\ov c\ov a\un g\ov d\un f}-4G^{\ov c\ov d\un f\ov a\un g}-6\tilde G^{\ov a\ov d\un g\ov c\un f}\}+D_{\un g}F^{\un d\ov c}{}_{\ov d}\{-16\tilde G^{\ov a\ov b\un f\ov d\un g}+8G^{\un f\ov a\ov b\ov d\un g}-8G^{\un g\ov a\ov b\ov d\un f}+8G^{\un f\ov d\un g\ov a\ov b}-8G^{\un g\ov d\un f\ov a\ov b}\}+G^{\ov a\ov b}{}_{\ov d\un g}\{-2D^{\un d}D^{\un g}F^{\un f\ov c\ov d}-4D^{\un f}D^{\ov c}F^{\ov d\un d\un g}-2D^{\un f}D^{\un d}F^{\un g\ov c\ov d}+4D^{\un f}D^{\un g}F^{\un d\ov c\ov d}+4D^{\un g}D^{\ov c}F^{\ov d\un d\un f}\}+D^{\ov c}F_{\un g}{}^{\ov a}{}_{\ov d}\{16G^{\un f\ov d\ov b\un d\un g}-2G^{\un d\ov d\un g\ov b\un f}+12G^{\un f\ov b\un d\ov d\un g}-16G^{\un f\ov d\un g\ov b\un d}\}%
+D^{\un d}F_{\un g}{}^{\ov c}{}_{\ov d}\{-4G^{\un f\ov a\ov b\ov d\un g}+8G^{\un g\ov a\ov b\ov d\un f}-4G^{\un f\ov d\un g\ov a\ov b}+8G^{\un g\ov d\un f\ov a\ov b}\}+D^{\un f}F_{\un g}{}^{\ov b}{}_{\ov d}\{-16G^{\ov c\ov a\un d\ov d\un g}+24G^{\ov c\ov a\un g\ov d\un d}+24G^{\ov c\ov d\un d\ov a\un g}-20G^{\ov c\ov d\un g\ov a\un d}\}+D^{\un f}F_{\un g}{}^{\ov c}{}_{\ov d}\{-12\tilde G^{\ov a\ov b\un d\ov d\un g}-8G^{\un g\ov a\ov b\ov d\un d}+12G^{\un d\ov d\un g\ov a\ov b}-12G^{\un g\ov d\un d\ov a\ov b}\}+D_{\un g}F^{\un d\un f}{}_{\un h}\{-4G^{\un g\ov a\ov b\ov c\un h}+4G^{\un h\ov a\ov b\ov c\un g}-4G^{\un g\ov c\un h\ov a\ov b}+4G^{\un h\ov c\un g\ov a\ov b}\}+D^{\ov c}F_{\un g}{}^{\ov b}{}_{\ov d}\{-4G^{\un d\ov a\un g\ov d\un f}-4G^{\un f\ov a\un d\ov d\un g}+8G^{\un f\ov d\un g\ov a\un d}\}+G^{\ov a}{}_{\un g}{}^{\ov b}{}_{\un h}\{4D^{\un d}D^{\ov c}F^{\un f\un g\un h}-2D^{\un d}D^{\un g}F^{\ov c\un f\un h}+4D^{\un d}D^{\un h}F^{\ov c\un f\un g}\}+F_{\un g}{}^{\ov a\ov b}\{-2D^{\ov c}F^{\un d}{}_{\ov d\ov e}D^{\un f}F^{\un g\ov d\ov e}-4D_{\ov d}F^{\un f\ov c}{}_{\ov e}D^{\ov d}F^{\ov e\un d\un g}\}+D^{\ov a}F^{\un d}{}_{\ov d\ov e}\{-2G^{\ov b\ov d\ov e\ov c\un f}-2G^{\ov c\ov d\ov e\ov b\un f}\}+D^{\ov c}F^{\un f}{}_{\un g\un h}\{4G^{\un d\ov a\un g\ov b\un h}-4G^{\un d\ov b\un g\ov a\un h}\}+D^{\un d}F^{\un f}{}_{\un g\un h}\{4G^{\ov c\ov a\un g\ov b\un h}-4G^{\ov c\ov b\un g\ov a\un h}\}+D_{\ov d}F^{\un d\ov a}{}_{\ov e}\{4G^{\ov c\ov e\ov b\ov d\un f}+8G^{\ov d\ov e\ov b\ov c\un f}\}+D_{\un g}D^{\un f}F_{\un h}{}^{\ov a\ov b}\{-4G^{\ov c\un g\un d\un h}+4G^{\ov c\un h\un d\un g}\}+D_{\ov d}D^{\ov c}F_{\un g}{}^{\ov a\ov b}\{8G^{\ov d\un d\un f\un g}-8G^{\ov d\un f\un d\un g}\}+G_{\ov d}{}^{\ov a\un d\ov b}{}_{\un g}\{-4D^{\ov c}F^{\ov d\un f\un g}-4D^{\ov d}F^{\ov c\un f\un g}\}%
+G^{\ov a\un d}{}_{\ov d\un g}\{-2D^{\ov c}D^{\un f}F^{\un g\ov b\ov d}+4D^{\ov c}D^{\un g}F^{\un f\ov b\ov d}\}+G^{\ov b\un d}{}_{\ov d\un g}\{4D^{\ov c}D^{\un f}F^{\un g\ov a\ov d}-8D^{\ov c}D^{\un g}F^{\un f\ov a\ov d}\}+G^{\un d}{}_{\un g}\{2D^{\un f}D^{\ov c}F^{\un g\ov a\ov b}-D^{\un g}D^{\ov c}F^{\un f\ov a\ov b}\}+4D^{\ov b}F^{\un d}{}_{\ov d\ov e}G^{\ov a\ov d\ov e\ov c\un f}-2D^{\ov c}F^{\ov b\un f}{}_{\un g}G^{\ov a\un d\un g}+8D^{\ov c}F^{\un d}{}_{\un g\un h}G^{\un f\ov b\un g\ov a\un h}-8D^{\un d}F_{\un g}{}^{\ov a\ov c}G^{\ov b\un g\un f}+2D^{\un f}F_{\un g}{}^{\ov a\ov b}G^{\ov c\un d\un g}+8D^{\un f}F_{\un g}{}^{\ov a}{}_{\ov d}G^{\ov c\ov b\un d\ov d\un g}-4D_{\un g}F^{\ov c\un f}{}_{\un h}G^{\un d\ov b\un h\ov a\un g}+2D_{\un g}F^{\un d\ov a\ov b}G^{\ov c\un f\un g}+8D_{\ov d}F^{\un d\ov b}{}_{\ov e}G^{\ov c\ov a\ov e\ov d\un f}-2D^{\ov c}D^{\ov b}F^{\un f}{}_{\ov d\ov e}G^{\ov d\ov e\ov a\un d}-2D^{\un d}D^{\ov c}F_{\un g}{}^{\ov a}{}_{\ov d}G^{\ov b\un f\ov d\un g}-4D^{\un d}D^{\ov c}F_{\un g}{}^{\ov b}{}_{\ov d}G^{\ov a\un g\ov d\un f}+4D^{\un f}D_{\un g}F^{\un d\ov b}{}_{\ov d}G^{\ov a\ov d\ov c\un g}+D_{\un g}D^{\ov c}F^{\un d\ov a\ov b}G^{\un f\un g}\big)+F_{\un f}{}^{\ov b}{}_{\ov c}\big(D_{\un g}F^{\un e\un f}{}_{\un h}\{12G^{\un g\ov a\ov c\un h\un d}+8G^{\un h\ov c\ov a\un g\un d}-8G^{\un d\ov a\un g\ov c\un h}-8G^{\un d\ov a\un h\ov c\un g}+8G^{\un d\ov c\un g\ov a\un h}+12G^{\un g\ov a\un d\ov c\un h}-12G^{\un g\ov c\un d\ov a\un h}+8G^{\un g\ov c\un h\ov a\un d}+2G^{\un h\ov a\un d\ov c\un g}+12G^{\un h\ov c\un d\ov a\un g}-8G^{\un h\ov c\un g\ov a\un d}\}+D^{\un f}F_{\un g}{}^{\ov c}{}_{\ov d}\{12G^{\un d\ov a\ov d\un e\un g}+20G^{\un d\ov a\un g\ov d\un e}+8G^{\un d\ov d\un e\ov a\un g}+28G^{\un d\ov d\un g\ov a\un e}+8G^{\un e\ov d\un d\ov a\un g}%
-20G^{\un e\ov d\un g\ov a\un d}+28G^{\un g\ov d\un e\ov a\un d}\}+D_{\un g}F^{\un f\ov c}{}_{\ov d}\{2F^{\un e\un g}{}_{\un h}D^{\un h}F^{\un d\ov a\ov d}-8G^{\un d\ov a\ov d\un e\un g}-12G^{\un d\ov a\un g\ov d\un e}-28G^{\un d\ov d\un g\ov a\un e}-20G^{\un e\ov d\un d\ov a\un g}+20G^{\un e\ov d\un g\ov a\un d}-14G^{\un g\ov d\un e\ov a\un d}\}+D_{\ov d}F^{\un e\un f}{}_{\un g}\{4G^{\ov d\ov a\un g\ov c\un d}-4G^{\ov d\ov c\un g\ov a\un d}-4\tilde G^{\ov a\ov c\un d\ov d\un g}+8\tilde G^{\ov a\ov c\un g\ov d\un d}+4G^{\un d\ov a\ov c\ov d\un g}+4G^{\un d\ov d\un g\ov a\ov c}-4G^{\un g\ov d\un d\ov a\ov c}\}+D^{\un d}D_{\ov d}F_{\un g}{}^{\ov a\ov c}\{16G^{\ov d\un e\un f\un g}-16G^{\ov d\un f\un e\un g}+16G^{\ov d\un g\un e\un f}-12\tilde G^{\ov d\un e\un f\un g}+8\tilde G^{\ov d\un f\un e\un g}+4\tilde G^{\ov d\un g\un e\un f}\}+F_{\un g}{}^{\ov a}{}_{\ov d}\{F^{\un e\un f}{}_{\un h}\big[-12D^{\un d}D^{\un g}F^{\un h\ov c\ov d}+2D^{\un d}D^{\un h}F^{\un g\ov c\ov d}-4D^{\un h}D^{\un d}F^{\un g\ov c\ov d}+8D^{\un h}D^{\un g}F^{\un d\ov c\ov d}\big]-4D^{\un d}F^{\un g\ov d}{}_{\ov e}D^{\un f}F^{\un e\ov c\ov e}\}+D_{\un g}F^{\un d\ov a}{}_{\ov d}\{14G^{\un e\ov d\ov c\un g\un f}+24G^{\un g\ov c\ov d\un e\un f}+8G^{\un e\ov c\un f\ov d\un g}+20G^{\un e\ov c\un g\ov d\un f}-28G^{\un f\ov c\un e\ov d\un g}\}+D^{\ov c}F^{\un f}{}_{\ov d\ov e}\{-4G^{\ov a\ov e\un d\ov d\un e}-4\tilde G^{\ov d\ov e\un e\ov a\un d}+2G^{\un e\ov d\ov e\ov a\un d}+2G^{\un e\ov a\un d\ov d\ov e}\}+D_{\un g}F^{\un f\ov a\ov c}\{\tfrac{1}{2}G^{\un d\un g\un e}-\tfrac{5}{2}G^{\un e\un d\un g}+2G^{\un g\un d\un e}\}+D_{\ov d}F^{\un d\ov a}{}_{\ov e}\{-8G^{\ov d\ov c\un f\ov e\un e}+6\tilde G^{\ov e\ov c\un f\ov d\un e}-20G^{\un f\ov d\un e\ov e\ov c}\}+D_{\un g}D_{\ov d}F^{\un f\ov a\ov c}\{-10G^{\ov d\un e\un d\un g}%
+8G^{\ov d\un g\un d\un e}+4\tilde G^{\ov d\un e\un d\un g}\}+D^{\un d}F_{\un g}{}^{\ov a}{}_{\ov d}\{-40G^{\un g\ov c\ov d\un e\un f}+28G^{\un f\ov c\un e\ov d\un g}\}+D^{\un e}F^{\un f}{}_{\un g\un h}\{-8G^{\un d\ov a\un g\ov c\un h}+14G^{\un g\ov a\un d\ov c\un h}\}+D_{\un g}F^{\un d\un e}{}_{\un h}\{-6G^{\un g\ov c\un h\ov a\un f}+6G^{\un h\ov c\un g\ov a\un f}\}+D_{\ov d}F^{\un f\ov c}{}_{\ov e}\{-32G^{\ov d\ov a\un e\ov e\un d}+14G^{\ov d\ov e\un e\ov a\un d}\}+D_{\un g}D_{\ov d}F^{\un d\ov a\ov c}\{-4\tilde G^{\ov d\un f\un e\un g}-4\tilde G^{\ov d\un g\un e\un f}\}+D_{\ov d}D^{\un f}F_{\un g}{}^{\ov a\ov c}\{-8G^{\ov d\un d\un e\un g}-8G^{\ov d\un g\un d\un e}\}+D_{\ov d}D_{\un g}F^{\un f\ov a\ov c}\{4G^{\ov d\un d\un e\un g}+4G^{\ov d\un g\un d\un e}\}+G_{\ov d\ov e}{}^{\ov c\un f}\{-4D^{\un d}D^{\ov a}F^{\un e\ov d\ov e}+2D^{\un e}D^{\ov a}F^{\un d\ov d\ov e}\}+G^{\ov a}{}_{\un g}{}^{\ov c}{}_{\un h}\{-4D^{\un d}D^{\un f}F^{\un e\un g\un h}-4D^{\un d}D^{\un g}F^{\un e\un f\un h}\}+G^{\ov c}{}_{\un g\ov d}{}^{\un f}\{4D^{\un d}D^{\un e}F^{\un g\ov a\ov d}-4D^{\un d}D^{\un g}F^{\un e\ov a\ov d}\}+G^{\un d}{}_{\un g}\{-\tfrac{1}{2}D^{\un g}D^{\un e}F^{\un f\ov a\ov c}+D^{\un g}D^{\un f}F^{\un e\ov a\ov c}\}+G^{\un e}{}_{\un g}\{2D^{\un d}D^{\un f}F^{\un g\ov a\ov c}-D^{\un d}D^{\un g}F^{\un f\ov a\ov c}\}+G^{\un f}{}_{\un g}\{-\tfrac{5}{4}D^{\un d}D^{\un e}F^{\un g\ov a\ov c}+2D^{\un d}D^{\un g}F^{\un e\ov a\ov c}\}-8D^{\un d}F^{\un e}{}_{\un g\un h}G^{\un f\ov a\un g\ov c\un h}+8D^{\un d}F^{\un f}{}_{\un g\un h}G^{\un e\ov a\un g\ov c\un h}+8D^{\un e}F_{\un g}{}^{\ov a}{}_{\ov d}G^{\un d\ov d\un f\ov c\un g}-8D^{\un f}F_{\un g}{}^{\ov a}{}_{\ov d}G^{\un d\ov d\un e\ov c\un g}+8D_{\ov d}F^{\un d\un f}{}_{\un g}G^{\ov d\ov a\un e\ov c\un g}-2D_{\ov d}F^{\un f\ov a\ov c}G^{\ov d\un d\un e}%
+4D_{\ov d}F^{\un f\ov a}{}_{\ov e}G^{\un d\ov e\ov c\ov d\un e}-4D^{\un d}D^{\un f}F_{\un g}{}^{\ov a}{}_{\ov d}G^{\ov c\un g\ov d\un e}-4D^{\un d}D_{\un g}F^{\un e\ov c}{}_{\ov d}G^{\ov a\un g\ov d\un f}-4D^{\un d}D_{\ov d}F^{\un f\ov a}{}_{\ov e}G^{\ov c\ov e\ov d\un e}+4D_{\un g}D_{\ov d}F^{\un e\ov a\ov c}G^{\ov d\un f\un d\un g}\big)+F_{\un f\ov c\ov d}\big(F_{\un g}{}^{\ov a\ov b}\{F^{\un f\un g}{}_{\un h}\big[-2D^{\un e}D^{\un d}F^{\un h\ov c\ov d}+D^{\un e}D^{\un h}F^{\un d\ov c\ov d}+3D^{\un h}D^{\un d}F^{\un e\ov c\ov d}\big]-4D^{\ov c}F_{\ov e}{}^{\un f\un g}D^{\ov d}F^{\ov e\un d\un e}-4D_{\ov e}F^{\ov c\un f\un g}D^{\ov e}F^{\ov d\un d\un e}\}+D^{\ov d}F^{\un d\un e}{}_{\un g}\{2\tilde G^{\ov a\ov b\un g\ov c\un f}-2G^{\un g\ov a\ov b\ov c\un f}+2G^{\un f\ov c\un g\ov a\ov b}-2G^{\un g\ov c\un f\ov a\ov b}\}+D_{\un g}F^{\un e\ov a\ov b}\{-3G^{\un d\ov d\un f\ov c\un g}-8G^{\un f\ov c\un d\ov d\un g}-8G^{\un f\ov c\un g\ov d\un d}-G^{\un g\ov d\un f\ov c\un d}\}+D^{\ov b}F^{\un f\ov c}{}_{\ov e}\{-10G^{\ov a\ov e\un d\ov d\un e}+20G^{\ov a\ov e\un e\ov d\un d}-8\tilde G^{\ov d\ov e\un e\ov a\un d}\}+D_{\un g}F^{\un f\ov b\ov c}\{-4G^{\un d\ov a\un e\ov d\un g}+20G^{\un d\ov a\un g\ov d\un e}-8G^{\un g\ov a\un d\ov d\un e}\}+D^{\un d}D^{\ov a}F_{\un g}{}^{\ov c\ov d}\{6G^{\ov b\un e\un f\un g}+8G^{\ov b\un g\un e\un f}+4\tilde G^{\ov b\un f\un e\un g}\}+D_{\un g}D^{\ov a}F^{\un d\ov c\ov d}\{-6G^{\ov b\un e\un f\un g}-4G^{\ov b\un g\un e\un f}-2\tilde G^{\ov b\un f\un e\un g}\}+D^{\ov a}F_{\ov e}{}^{\un d\un f}\{2G^{\ov b\ov c\ov d\ov e\un e}+2G^{\ov e\ov c\ov d\ov b\un e}\}+D^{\ov a}F_{\ov e}{}^{\un e\un f}\{-4G^{\ov b\ov c\ov d\ov e\un d}-4G^{\ov e\ov c\ov d\ov b\un d}\}+D^{\ov b}F^{\un f\ov d}{}_{\ov e}\{-4G^{\un e\ov c\ov e\ov a\un d}-4G^{\un e\ov a\un d\ov c\ov e}\}%
+D_{\ov e}F^{\un f\ov a\ov d}\{-8G^{\ov e\ov b\un e\ov c\un d}+28G^{\ov e\ov c\un e\ov b\un d}\}+D_{\ov e}F^{\un f\ov b\ov c}\{-32G^{\ov e\ov a\un e\ov d\un d}+14G^{\ov e\ov d\un e\ov a\un d}\}+D^{\un d}D^{\un f}F_{\un g}{}^{\ov a\ov c}\{-16G^{\ov b\un e\ov d\un g}+20G^{\ov b\un g\ov d\un e}\}+D^{\un d}D_{\un g}F^{\un e\ov c\ov d}\{2G^{\ov a\un f\ov b\un g}-\tfrac{5}{4}G^{\ov a\un g\ov b\un f}\}+D^{\un d}D_{\un g}F^{\un f\ov a\ov c}\{8G^{\ov b\un e\ov d\un g}-12G^{\ov b\un g\ov d\un e}\}+D^{\un e}D_{\un g}F^{\un f\ov a\ov c}\{-8G^{\ov b\un d\ov d\un g}+2G^{\ov b\un g\ov d\un d}\}+G_{\ov e}{}^{\ov b\ov a\ov c\un f}\{4D^{\ov d}F^{\ov e\un d\un e}+4D^{\ov e}F^{\ov d\un d\un e}\}+G_{\ov e}{}^{\ov c\ov d\ov b\un f}\{-4D^{\un d}F^{\un e\ov a\ov e}+2D^{\un e}F^{\un d\ov a\ov e}\}+G^{\ov b}{}_{\ov e}{}^{\ov d\un f}\{8D^{\un d}D^{\ov c}F^{\un e\ov a\ov e}-4D^{\un e}D^{\ov c}F^{\un d\ov a\ov e}\}+G^{\ov c}{}_{\ov e}{}^{\ov b\un d}\{4D^{\ov a}D^{\un e}F^{\un f\ov d\ov e}-8D^{\ov a}D^{\un f}F^{\un e\ov d\ov e}\}+G^{\ov c}{}_{\ov e}{}^{\ov b\un e}\{-2D^{\ov a}D^{\un d}F^{\un f\ov d\ov e}+4D^{\ov a}D^{\un f}F^{\un d\ov d\ov e}\}+G^{\ov c}{}_{\ov e}{}^{\ov b\un f}\{-8D^{\un d}D^{\ov a}F^{\un e\ov d\ov e}+4D^{\un e}D^{\ov a}F^{\un d\ov d\ov e}\}+G^{\ov a\un d\ov c}{}_{\un g}\{12D^{\un f}D^{\un e}F^{\un g\ov b\ov d}-7D^{\un f}D^{\un g}F^{\un e\ov b\ov d}\}+G^{\ov b}{}_{\un g}{}^{\ov d\un f}\{2D^{\un d}D^{\un e}F^{\un g\ov a\ov c}-4D^{\un d}D^{\un g}F^{\un e\ov a\ov c}\}+G^{\ov b\un d\un f}{}_{\un g}\{-4D^{\un e}D^{\ov a}F^{\un g\ov c\ov d}+8D^{\un g}D^{\ov a}F^{\un e\ov c\ov d}\}+G^{\ov c\un f\un d}{}_{\un g}\{4D^{\ov d}D^{\un e}F^{\un g\ov a\ov b}-2D^{\ov d}D^{\un g}F^{\un e\ov a\ov b}\}+G^{\ov d\un f\un e}{}_{\un g}\{8D^{\un d}D^{\ov c}F^{\un g\ov a\ov b}-4D^{\un g}D^{\ov c}F^{\un d\ov a\ov b}\}%
-4D^{\ov b}F^{\un d\un f}{}_{\un g}G^{\ov a\ov d\un e\ov c\un g}+2D^{\ov b}F^{\un e\un f}{}_{\un g}G^{\ov a\ov d\un d\ov c\un g}-8D^{\un d}F^{\un f\ov c}{}_{\ov e}G^{\ov d\ov a\ov b\ov e\un e}-6D^{\un d}F_{\un g}{}^{\ov a\ov b}G^{\un f\ov c\un e\ov d\un g}+6D^{\un e}F_{\un g}{}^{\ov a\ov b}G^{\un f\ov c\un g\ov d\un d}-2D^{\un f}F_{\un g}{}^{\ov a\ov b}G^{\un d\ov d\un g\ov c\un e}+4D_{\un g}F^{\un f\ov b\ov d}G^{\un e\ov c\un d\ov a\un g}+2D_{\ov e}F^{\ov a\un d\un f}G^{\ov e\ov c\ov d\ov b\un e}-4D_{\ov e}F^{\ov a\un e\un f}G^{\ov e\ov c\ov d\ov b\un d}-8D_{\ov e}F^{\un e\ov a\ov b}G^{\un f\ov c\un d\ov d\ov e}-16D_{\ov e}F^{\un f\ov a\ov b}G^{\un e\ov c\un d\ov d\ov e}+2D_{\ov e}F^{\un f\ov a\ov c}G^{\un d\ov d\ov b\ov e\un e}-\tfrac{3}{4}D^{\un d}D^{\un e}F_{\un g}{}^{\ov c\ov d}G^{\ov a\un f\ov b\un g}+D^{\un d}D_{\un g}F^{\ov b\un e\un f}G^{\ov c\ov d\ov a\un g}-2D^{\un d}D_{\ov e}F^{\un f\ov a\ov b}G^{\ov c\ov d\ov e\un e}-4D^{\un d}D_{\ov e}F^{\un f\ov b\ov d}G^{\ov a\ov c\ov e\un e}+12D^{\un e}D^{\un f}F_{\un g}{}^{\ov a\ov c}G^{\ov b\un d\ov d\un g}\big)+F_{\ov c\un f\un g}\big(D^{\un f}F^{\un e\ov b}{}_{\ov d}\{2G^{\ov c\ov d\un g\ov a\un d}+2\tilde G^{\ov a\ov d\un d\ov c\un g}-2G^{\un d\ov a\ov d\ov c\un g}-2G^{\un d\ov c\un g\ov a\ov d}+4G^{\un g\ov c\un d\ov a\ov d}\}+D_{\un h}F^{\un d\un e\un f}\{2\tilde G^{\ov a\ov b\un h\ov c\un g}+2G^{\un g\ov a\ov b\ov c\un h}-2G^{\un h\ov a\ov b\ov c\un g}+2G^{\un g\ov c\un h\ov a\ov b}-2G^{\un h\ov c\un g\ov a\ov b}\}+D^{\ov c}F_{\ov d}{}^{\un e\un g}\{4G^{\ov d\ov a\un d\ov b\un f}-4G^{\un d\ov a\ov b\ov d\un f}-4G^{\un d\ov d\un f\ov a\ov b}\}+D_{\ov d}F^{\ov c\un d\un g}\{-8G^{\ov d\ov a\un e\ov b\un f}-8\tilde G^{\ov b\ov a\un f\ov d\un e}\}+D^{\un d}D_{\un h}F^{\un f\ov a\ov b}\{-2G^{\ov c\un g\un e\un h}+4G^{\ov c\un h\un e\un g}\}%
+G^{\ov a\ov b}{}_{\ov d}{}^{\un f}\{-4D^{\un e}D^{\ov c}F^{\ov d\un d\un g}+4D^{\un g}D^{\ov c}F^{\ov d\un d\un e}\}+G^{\ov b\un d}{}_{\ov d}{}^{\un f}\{12D^{\un e}D^{\ov c}F^{\un g\ov a\ov d}-24D^{\un g}D^{\ov c}F^{\un e\ov a\ov d}\}+G^{\ov b\un e}{}_{\ov d}{}^{\un f}\{-16D^{\un d}D^{\ov c}F^{\un g\ov a\ov d}+18D^{\un g}D^{\ov c}F^{\un d\ov a\ov d}\}+G^{\ov c\un g\un d}{}_{\un h}\{6D^{\un h}D^{\un e}F^{\un f\ov a\ov b}-2D^{\un h}D^{\un f}F^{\un e\ov a\ov b}\}-2D^{\ov c}F^{\un d\ov a\ov b}G^{\un g\un e\un f}-16D^{\ov c}F^{\un d\ov a}{}_{\ov d}G^{\un g\ov b\un e\ov d\un f}+4D^{\un d}F^{\un e\ov b}{}_{\ov d}G^{\ov c\ov a\un g\ov d\un f}-4D^{\un d}F^{\un e\un f}{}_{\un h}G^{\ov c\ov a\un g\ov b\un h}-6D^{\un d}F^{\un g\ov a\ov c}G^{\ov b\un e\un f}-12D^{\un e}F^{\un d\ov b}{}_{\ov d}G^{\ov c\ov d\un g\ov a\un f}-4D^{\un f}F^{\un d\ov a}{}_{\ov d}G^{\ov c\ov b\un g\ov d\un e}+4D_{\ov d}F^{\ov c\un e\un g}G^{\ov d\ov a\un d\ov b\un f}+8D^{\ov c}D_{\ov d}F^{\un g\ov a\ov b}G^{\ov d\un d\un e\un f}-2D^{\un d}D^{\un e}F^{\ov c\un g}{}_{\un h}G^{\ov a\un h\ov b\un f}-2D^{\un d}D^{\un e}F^{\un f\ov a}{}_{\ov d}G^{\ov b\ov d\ov c\un g}\big)+F^{\un e}{}_{\un f\un g}\big(D^{\ov b}F^{\un g}{}_{\ov c\ov d}\{8G^{\ov a\ov d\un f\ov c\un d}-4\tilde G^{\ov c\ov d\un f\ov a\un d}+2G^{\un f\ov c\ov d\ov a\un d}-4G^{\un d\ov a\un f\ov c\ov d}+2G^{\un f\ov a\un d\ov c\ov d}\}+G^{\un g}{}_{\un h}\{-D^{\un d}D^{\un f}F^{\un h\ov a\ov b}+2D^{\un d}D^{\un h}F^{\un f\ov a\ov b}+D^{\un f}D^{\un d}F^{\un h\ov a\ov b}-2D^{\un f}D^{\un h}F^{\un d\ov a\ov b}\}+G^{\ov b\un g}{}_{\ov c\un h}\{-6D^{\un d}D^{\un f}F^{\un h\ov a\ov c}+12D^{\un d}D^{\un h}F^{\un f\ov a\ov c}-4D^{\un f}D^{\un h}F^{\un d\ov a\ov c}\}+D_{\un h}F^{\un d\ov a}{}_{\ov c}\{4G^{\un f\ov b\un h\ov c\un g}-20G^{\un f\ov c\un h\ov b\un g}\}%
+D_{\ov c}F^{\un g\ov b}{}_{\ov d}\{-16G^{\ov c\ov a\un f\ov d\un d}+12G^{\ov c\ov d\un f\ov a\un d}\}+D^{\un d}D_{\un h}F^{\un f\ov b}{}_{\ov c}\{4G^{\ov a\un g\ov c\un h}-4G^{\ov a\un h\ov c\un g}\}+D_{\un h}D_{\ov c}F^{\un g\ov a\ov b}\{-4G^{\ov c\un f\un d\un h}+12G^{\ov c\un h\un d\un f}\}-\tfrac{1}{2}F^{\un g\ov a\ov b}D^{\un f}F_{\un h\ov c\ov d}D^{\un h}F^{\un d\ov c\ov d}+4D^{\ov a}F^{\un d}{}_{\ov c\ov d}\tilde G^{\ov c\ov d\un f\ov b\un g}+2D^{\ov a}F^{\un g}{}_{\ov c\ov d}\tilde G^{\ov c\ov d\un f\ov b\un d}-4D^{\ov b}F^{\un d}{}_{\ov c\ov d}\tilde G^{\ov c\ov d\un f\ov a\un g}-12D^{\ov b}F^{\un f}{}_{\ov c\ov d}G^{\ov a\ov c\un d\ov d\un g}+22D^{\un d}F_{\un h}{}^{\ov a}{}_{\ov c}G^{\un f\ov c\un h\ov b\un g}-4D^{\un d}F_{\ov c}{}^{\un f}{}_{\un h}G^{\ov c\ov a\un h\ov b\un g}-10D^{\un f}F_{\un h}{}^{\ov a}{}_{\ov c}G^{\un d\ov c\un h\ov b\un g}-16D_{\ov c}F^{\un d\ov a}{}_{\ov d}G^{\ov c\ov d\un f\ov b\un g}+4D_{\ov c}F^{\un f\ov a\ov b}G^{\ov c\un d\un g}+16D_{\ov c}F^{\un f\ov a}{}_{\ov d}G^{\ov c\ov d\un d\ov b\un g}-4D_{\ov c}F^{\un g\ov a}{}_{\ov d}G^{\ov c\ov d\un f\ov b\un d}+4D^{\un d}D_{\un h}F^{\un f\ov a}{}_{\ov c}G^{\ov b\un h\ov c\un g}\big)+F_{\un f}{}^{\ov a\ov b}\big(D_{\un g}F^{\un e\un f}{}_{\un h}\{\tfrac{5}{2}G^{\un d\un g\un h}-3G^{\un g\un d\un h}-G^{\un g\un h\un d}+\tfrac{1}{2}G^{\un h\un d\un g}+G^{\un h\un g\un d}\}+G_{\ov c\un g}{}^{\un d}{}_{\un h}\{-2D^{\un g}D^{\ov c}F^{\un e\un f\un h}-4D^{\un g}D^{\un e}F^{\ov c\un f\un h}-2D^{\un g}D^{\un h}F^{\ov c\un e\un f}+2D^{\un h}D^{\ov c}F^{\un e\un f\un g}+2D^{\un h}D^{\un e}F^{\ov c\un f\un g}\}+D_{\un g}F^{\un d}{}_{\ov c\ov d}\{-3G^{\un g\ov c\ov d\un e\un f}+4G^{\un f\ov c\un g\ov d\un e}-4G^{\un g\ov c\un f\ov d\un e}\}+G_{\ov c\un g}{}^{\un e}{}_{\un h}\{4D^{\un d}D^{\un g}F^{\ov c\un f\un h}%
-2D^{\un d}D^{\un h}F^{\ov c\un f\un g}+2D^{\un h}D^{\un g}F^{\ov c\un d\un f}\}+F^{\un e}{}_{\ov c\ov d}\{-4D^{\ov c}F_{\ov e}{}^{\un f}{}_{\un g}D^{\ov d}F^{\ov e\un d\un g}-4D_{\ov e}F^{\ov c\un f}{}_{\un g}D^{\ov e}F^{\ov d\un d\un g}\}+D^{\un d}F_{\un g\ov c\ov d}\{\tfrac{5}{2}G^{\un g\ov c\ov d\un e\un f}-4G^{\un e\ov d\un f\ov c\un g}\}+D_{\un g}F^{\un e}{}_{\ov c\ov d}\{-2G^{\un d\ov c\ov d\un g\un f}-4G^{\un d\ov d\un f\ov c\un g}\}+2D^{\un d}F^{\un f}{}_{\un g\un h}G^{\un g\un e\un h}-2D^{\un e}F^{\un d}{}_{\un g\un h}G^{\un f\un g\un h}+2D^{\un f}F_{\un g\ov c\ov d}G^{\un e\ov c\ov d\un g\un d}+4D_{\ov c}F^{\un d}{}_{\ov d\ov e}G^{\un f\ov d\ov e\ov c\un e}+6D_{\un g}D^{\un d}F^{\un e}{}_{\ov c\ov d}G^{\ov c\un g\ov d\un f}\big)+D_{\un f}F_{\un g\ov c\ov d}\big(D^{\ov b}F^{\un f\ov c\ov d}\{-4G^{\ov a\un d\un e\un g}+8G^{\ov a\un e\un d\un g}+4\tilde G^{\ov a\un g\un d\un e}\}+D^{\un d}F^{\un f\ov a\ov d}\{-48G^{\ov b\un e\ov c\un g}+56G^{\ov b\un g\ov c\un e}\}+D^{\un d}F^{\un f\ov c\ov d}\{3G^{\ov a\un e\ov b\un g}-3G^{\ov a\un g\ov b\un e}\}+D^{\un e}F^{\un g\ov c\ov d}\{G^{\ov a\un d\ov b\un f}-G^{\ov a\un f\ov b\un d}\}+D^{\un f}F^{\un d\ov a\ov d}\{14G^{\ov b\un e\ov c\un g}-28G^{\ov b\un g\ov c\un e}\}+D^{\un f}F^{\un d\ov c\ov d}\{-2G^{\ov a\un e\ov b\un g}+2G^{\ov a\un g\ov b\un e}\}+4F^{\ov b\un d\un f}G^{\ov a\ov d\un e\ov c\un g}-2F^{\ov b\un e\un f}G^{\ov a\ov d\un d\ov c\un g}-8D^{\ov b}F^{\un d\ov c\ov d}G^{\ov a\un f\un e\un g}+4D^{\ov b}F^{\un e\ov c\ov d}G^{\ov a\un f\un d\un g}-2D^{\ov c}F^{\un d\un e\un f}G^{\ov a\ov b\ov d\un g}-12D^{\ov c}F^{\un f\ov a\ov b}G^{\ov d\un g\un d\un e}+4D^{\ov c}F^{\un g\ov a\ov b}\tilde G^{\ov d\un e\un d\un f}-2D^{\ov d}F^{\un d\un e\un g}G^{\ov a\ov b\ov c\un f}-12D^{\ov d}F^{\un g\ov a\ov b}G^{\ov c\un f\un d\un e}%
+2D^{\un d}F^{\ov b\un e\un g}G^{\ov c\ov d\ov a\un f}+8D^{\un d}F^{\un e\ov a\ov d}G^{\ov b\un g\ov c\un f}+24D^{\un d}F^{\un g\ov a\ov d}G^{\ov b\un e\ov c\un f}+2D^{\un e}F^{\un g\ov a\ov c}G^{\ov b\un f\ov d\un d}\big)+F^{\un d\ov a}{}_{\ov c}\big(D_{\ov d}F_{\un f}{}^{\ov b}{}_{\ov e}\{-12\tilde G^{\ov c\ov e\un e\ov d\un f}+8G^{\un e\ov c\ov e\ov d\un f}+4G^{\un f\ov c\ov e\ov d\un e}+8G^{\un e\ov d\un f\ov c\ov e}-12G^{\un f\ov d\un e\ov c\ov e}\}+G^{\ov b}{}_{\un f\ov d\un g}\{5D^{\un e}D^{\un f}F^{\un g\ov c\ov d}-8D^{\un e}D^{\un g}F^{\un f\ov c\ov d}-D^{\un f}D^{\un e}F^{\un g\ov c\ov d}+10D^{\un f}D^{\un g}F^{\un e\ov c\ov d}\}+D_{\un f}F_{\un g}{}^{\ov b}{}_{\ov d}\{-12G^{\un f\ov c\ov d\un e\un g}+2G^{\un f\ov d\un g\ov c\un e}-2G^{\un g\ov d\un f\ov c\un e}\}+D_{\un f}F^{\un e}{}_{\un g\un h}\{-2G^{\un f\ov b\un g\ov c\un h}+2G^{\un g\ov b\un f\ov c\un h}\}+D_{\ov d}F_{\ov e}{}^{\un e}{}_{\un f}\{4G^{\ov d\ov c\ov b\ov e\un f}+4G^{\ov e\ov c\ov b\ov d\un f}\}+D_{\un f}D_{\ov d}F_{\un g}{}^{\ov b\ov c}\{12G^{\ov d\un f\un e\un g}-8G^{\ov d\un g\un e\un f}\}+G^{\ov b}{}_{\ov d\ov e\un f}\{8D^{\un e}D^{\ov e}F^{\un f\ov c\ov d}-12D^{\un f}D^{\ov e}F^{\un e\ov c\ov d}\}+G_{\ov d\ov e}{}^{\ov b}{}_{\un f}\{2D^{\un e}D^{\ov c}F^{\un f\ov d\ov e}-4D^{\un f}D^{\ov c}F^{\un e\ov d\ov e}\}+2D^{\ov b}F_{\un f\ov d\ov e}G^{\un e\ov c\un f\ov d\ov e}\big)+F^{\un d\un e}{}_{\un f}\big(D_{\un g}F_{\ov c}{}^{\un f}{}_{\un h}\{2\tilde G^{\ov a\ov b\un g\ov c\un h}-2\tilde G^{\ov a\ov b\un h\ov c\un g}-2G^{\un g\ov a\ov b\ov c\un h}+2G^{\un h\ov a\ov b\ov c\un g}-2G^{\un g\ov c\un h\ov a\ov b}+2G^{\un h\ov c\un g\ov a\ov b}\}+D^{\ov b}F_{\un g\ov c\ov d}\{-4G^{\ov a\ov d\un g\ov c\un f}+2G^{\un f\ov a\un g\ov c\ov d}-4G^{\un g\ov a\un f\ov c\ov d}\}+D^{\ov a}F_{\un g\ov c\ov d}\{-8G^{\ov b\ov d\un f\ov c\un g}%
-2\tilde G^{\ov c\ov d\un g\ov b\un f}\}+D_{\un g}F^{\un f}{}_{\un h\un i}\{-4G^{\un g\ov b\un h\ov a\un i}+4G^{\un h\ov b\un g\ov a\un i}\}+D_{\ov c}F_{\un g}{}^{\ov a}{}_{\ov d}\{16G^{\ov c\ov b\un f\ov d\un g}+8G^{\ov c\ov d\un g\ov b\un f}\}+D_{\un g}D_{\ov c}F_{\un h}{}^{\ov a\ov b}\{-2G^{\ov c\un g\un f\un h}+2G^{\ov c\un h\un f\un g}\}+G^{\ov a}{}_{\ov c\ov d\un g}\{-8D^{\un f}D^{\ov d}F^{\un g\ov b\ov c}+16D^{\un g}D^{\ov d}F^{\un f\ov b\ov c}\}+G_{\ov c\ov d}{}^{\ov b}{}_{\un g}\{2D^{\un f}D^{\ov a}F^{\un g\ov c\ov d}-4D^{\un g}D^{\ov a}F^{\un f\ov c\ov d}\}+12D_{\un g}F_{\un h}{}^{\ov b}{}_{\ov c}G^{\un f\ov c\un g\ov a\un h}+2D_{\ov c}F_{\un g}{}^{\ov a\ov b}G^{\ov c\un g\un f}\big)+G_{\ov c\un f}{}^{\un d}{}_{\un g}\big(D^{\ov c}F^{\un e\ov a}{}_{\ov d}\{-24D^{\un f}F^{\un g\ov b\ov d}+4D^{\un g}F^{\un f\ov b\ov d}\}+D^{\ov c}F^{\un e\ov b}{}_{\ov d}\{12D^{\un f}F^{\un g\ov a\ov d}+6D^{\un g}F^{\un f\ov a\ov d}\}+D^{\ov c}F_{\un h}{}^{\ov a\ov b}\{4D^{\un f}F^{\un e\un g\un h}-4D^{\un g}F^{\un e\un f\un h}\}+D^{\un e}F_{\un h}{}^{\ov a\ov b}\{12D^{\un f}F^{\ov c\un g\un h}-8D^{\un g}F^{\ov c\un f\un h}\}+D^{\un f}F_{\un h}{}^{\ov a\ov b}\{4D^{\ov c}F^{\un e\un g\un h}+8D^{\un e}F^{\ov c\un g\un h}\}+D^{\un g}F_{\un h}{}^{\ov a\ov b}\{-4D^{\ov c}F^{\un e\un f\un h}-4D^{\un e}F^{\ov c\un f\un h}\}+D_{\un h}F^{\un e\ov a\ov b}\{-2D^{\un f}F^{\ov c\un g\un h}+2D^{\un g}F^{\ov c\un f\un h}\}+6F^{\un f\ov a}{}_{\ov d}D^{\un g}D^{\ov c}F^{\un e\ov b\ov d}+6D^{\ov c}F^{\un f\ov a}{}_{\ov d}D^{\un g}F^{\un e\ov b\ov d}+12D^{\ov c}F^{\un f\ov b}{}_{\ov d}D^{\un g}F^{\un e\ov a\ov d}-12D^{\ov c}F^{\un g\ov a}{}_{\ov d}D^{\un f}F^{\un e\ov b\ov d}+16D^{\un f}F^{\un e\ov c}{}_{\ov d}D^{\ov d}F^{\un g\ov a\ov b}\big)+D_{\ov c}F_{\un f\ov d\ov e}\big(D^{\ov b}F^{\un e\ov d\ov e}\{-3G^{\ov a\un d\ov c\un f}%
+8G^{\ov a\un f\ov c\un d}\}+D^{\ov c}F^{\un e\ov a\ov e}\{28G^{\ov b\un d\ov d\un f}-16G^{\ov b\un f\ov d\un d}\}+D^{\ov c}F^{\un f\ov a\ov e}\{12G^{\ov b\un d\ov d\un e}-6G^{\ov b\un e\ov d\un d}\}+2F^{\un f\ov a\ov d}G^{\un d\ov e\ov b\ov c\un e}-4D^{\ov b}F^{\un d\ov d\ov e}G^{\ov a\un f\ov c\un e}-2D^{\ov b}F^{\un f\ov d\ov e}G^{\ov a\un d\ov c\un e}-4D^{\ov c}F^{\ov d\un e\un f}G^{\ov a\ov b\ov e\un d}+10D^{\ov c}F^{\un d\ov a\ov d}G^{\ov b\un e\ov e\un f}+D^{\ov c}F^{\un d\ov d\ov e}G^{\ov a\un e\ov b\un f}-D^{\ov c}F^{\un e\ov d\ov e}G^{\ov a\un d\ov b\un f}-2D^{\ov c}F^{\un f\ov a\ov b}G^{\ov d\un d\ov e\un e}+6D^{\un d}F^{\un f\ov a\ov c}G^{\ov d\ov e\ov b\un e}-2D^{\un e}F^{\un d\ov d\ov e}G^{\ov a\ov b\ov c\un f}-2D^{\un e}F^{\un f\ov d\ov e}G^{\ov a\ov b\ov c\un d}-2D^{\un f}F^{\un d\ov d\ov e}G^{\ov a\ov b\ov c\un e}\big)+F_{\un f}{}^{\ov a}{}_{\ov c}\big(D^{\un d}D^{\un f}F_{\un g}{}^{\ov c}{}_{\ov d}\{13G^{\ov b\un e\ov d\un g}-20G^{\ov b\un g\ov d\un e}\}+D^{\un e}D^{\un f}F_{\un g}{}^{\ov c}{}_{\ov d}\{-8G^{\ov b\un d\ov d\un g}+4G^{\ov b\un g\ov d\un d}\}+G_{\ov d}{}^{\un d\un e}{}_{\un g}\{8D^{\ov d}D^{\un f}F^{\un g\ov b\ov c}-4D^{\ov d}D^{\un g}F^{\un f\ov b\ov c}\}-8D^{\un e}F_{\un g}{}^{\ov b}{}_{\ov d}G^{\un d\ov c\un f\ov d\un g}+4D_{\ov d}F^{\un f\ov b}{}_{\ov e}G^{\un d\ov c\ov e\ov d\un e}-\tfrac{3}{4}D^{\un d}D^{\un f}F_{\un g}{}^{\ov b\ov c}G^{\un e\un g}-D^{\un d}D_{\un g}F^{\un e\ov b\ov c}G^{\un f\un g}+4D^{\un d}D_{\un g}F^{\un e\ov c}{}_{\ov d}G^{\ov b\un g\ov d\un f}-2D^{\un d}D_{\ov d}F^{\un f\ov c}{}_{\ov e}G^{\ov b\ov e\ov d\un e}+4D^{\un d}D_{\ov d}F_{\un g}{}^{\ov b\ov c}\tilde G^{\ov d\un e\un f\un g}+2D^{\un e}D_{\un g}F^{\un f\ov c}{}_{\ov d}G^{\ov b\un g\ov d\un d}-\tfrac{1}{2}D_{\un g}D^{\un f}F^{\un e\ov b\ov c}G^{\un d\un g}\big)%
+D^{\ov b}F_{\un f\ov c\ov d}\big(F^{\ov a\un d}{}_{\un g}\{-6G^{\un e\ov d\un f\ov c\un g}+12G^{\un f\ov d\un e\ov c\un g}\}+D^{\un d}F_{\un g}{}^{\ov c\ov d}\{-4G^{\ov a\un e\un f\un g}-4\tilde G^{\ov a\un g\un e\un f}\}+G^{\ov c\ov d}{}_{\ov e}{}^{\un f}\{4D^{\un d}F^{\un e\ov a\ov e}-2D^{\un e}F^{\un d\ov a\ov e}\}+16F^{\un d\un f}{}_{\un g}G^{\ov a\ov c\un e\ov d\un g}-D^{\ov a}F^{\un d\ov c\ov d}G^{\un e\un f}+2D^{\ov a}F^{\un e\ov c\ov d}G^{\un d\un f}-\tfrac{1}{2}D^{\ov a}F^{\un f\ov c\ov d}G^{\un d\un e}+2D^{\un e}F_{\un g}{}^{\ov c\ov d}G^{\ov a\un d\un f\un g}-8D_{\ov e}F^{\un d\ov c\ov d}G^{\ov a\un e\ov e\un f}+4D_{\ov e}F^{\un e\ov c\ov d}G^{\ov a\un d\ov e\un f}\big)+D_{\ov c}F_{\un f}{}^{\ov a\ov b}\big(F^{\un d}{}_{\ov d\ov e}\{-2\tilde G^{\ov d\ov e\un e\ov c\un f}+2G^{\un e\ov d\ov e\ov c\un f}+2G^{\un e\ov c\un f\ov d\ov e}\}+D^{\ov c}F_{\ov d}{}^{\un d}{}_{\un g}\{8G^{\ov d\un e\un f\un g}-8G^{\ov d\un f\un e\un g}\}+D_{\ov d}F^{\ov c\un d}{}_{\un g}\{8G^{\ov d\un e\un f\un g}-8G^{\ov d\un f\un e\un g}\}+4D^{\ov c}F^{\un d}{}_{\ov d\ov e}G^{\ov d\un f\ov e\un e}-8D^{\un d}F_{\un g}{}^{\ov c}{}_{\ov d}G^{\ov d\un g\un e\un f}-2D^{\un e}F^{\un d}{}_{\ov d\ov e}G^{\ov d\ov e\ov c\un f}+4D_{\ov d}F_{\ov e}{}^{\un d\un e}G^{\ov c\ov d\ov e\un f}-8D_{\ov d}F_{\ov e}{}^{\un d\un f}G^{\ov c\ov d\ov e\un e}\big)+D_{\ov c}F_{\un f}{}^{\ov b}{}_{\ov d}\big(D^{\un d}F_{\un g}{}^{\ov a\ov d}\{24G^{\ov c\un e\un f\un g}-24G^{\ov c\un f\un e\un g}+24G^{\ov c\un g\un e\un f}-12\tilde G^{\ov c\un e\un f\un g}\}+F^{\un d\un f}{}_{\un g}\{16G^{\ov c\ov a\un e\ov d\un g}+8\tilde G^{\ov a\ov d\un e\ov c\un g}\}-2D^{\ov c}F^{\un d\ov a\ov d}G^{\un e\un f}+4D^{\ov c}F^{\un e\ov a\ov d}G^{\un d\un f}-D^{\ov c}F^{\un f\ov a\ov d}G^{\un d\un e}+4D^{\un d}F^{\un f\ov d}{}_{\ov e}G^{\ov a\ov e\ov c\un e}%
+4D_{\un g}F^{\un d\ov a\ov d}\tilde G^{\ov c\un e\un f\un g}-30D_{\un g}F^{\un f\ov a\ov d}G^{\ov c\un e\un d\un g}\big)+G_{\un f\ov c\un g}{}^{\ov a\un d}\big(-8G^{\un g\ov b\ov c\un f\un e}+8G^{\un e\ov b\un f\ov c\un g}-28G^{\un e\ov b\un g\ov c\un f}+12G^{\un e\ov c\un f\ov b\un g}-12G^{\un e\ov c\un g\ov b\un f}-2G^{\un f\ov b\un e\ov c\un g}-12G^{\un f\ov b\un g\ov c\un e}-12G^{\un f\ov c\un e\ov b\un g}+4G^{\un f\ov c\un g\ov b\un e}+12G^{\un g\ov b\un f\ov c\un e}+20G^{\un g\ov c\un e\ov b\un f}-4G^{\un g\ov c\un f\ov b\un e}\big)+G_{\un f\un g}\big(F^{\ov b\un g}{}_{\un h}\{D^{\un d}D^{\un e}F^{\ov a\un f\un h}+2D^{\un d}D^{\un h}F^{\ov a\un e\un f}\}+D^{\un e}F^{\un g\ov b}{}_{\ov c}\{3D^{\un d}F^{\un f\ov a\ov c}-\tfrac{9}{2}D^{\un f}F^{\un d\ov a\ov c}\}+D^{\ov a}F_{\ov c}{}^{\un d\un f}D^{\ov b}F^{\ov c\un e\un g}-2D^{\ov a}F_{\ov c}{}^{\un e\un f}D^{\ov b}F^{\ov c\un d\un g}-D^{\un d}F^{\un g\ov b}{}_{\ov c}D^{\un e}F^{\un f\ov a\ov c}-2D^{\un e}F^{\un d\un f}{}_{\un h}D^{\un g}F^{\un h\ov a\ov b}+\tfrac{3}{2}D^{\un f}F^{\un d\ov a}{}_{\ov c}D^{\un g}F^{\un e\ov b\ov c}-2D^{\un f}F^{\un d\ov b}{}_{\ov c}D^{\un g}F^{\un e\ov a\ov c}+D_{\ov c}F^{\ov a\un d\un f}D^{\ov c}F^{\ov b\un e\un g}-2D_{\ov c}F^{\ov a\un e\un f}D^{\ov c}F^{\ov b\un d\un g}\big)+G_{\ov c\un f\ov d\un g}\big(F^{\ov b\un d\un g}\{8D^{\un e}D^{\ov a}F^{\un f\ov c\ov d}-16D^{\un f}D^{\ov a}F^{\un e\ov c\ov d}\}+F^{\ov b\un e\un g}\{-12D^{\un d}D^{\ov a}F^{\un f\ov c\ov d}+12D^{\un f}D^{\ov a}F^{\un d\ov c\ov d}\}+F^{\un d\ov c\ov d}\{-2D^{\un g}D^{\un e}F^{\un f\ov a\ov b}+4D^{\un g}D^{\un f}F^{\un e\ov a\ov b}\}-4F^{\un d\ov b\ov d}D^{\un g}D^{\un e}F^{\un f\ov a\ov c}-2D^{\un e}F^{\un d\ov c\ov d}D^{\un f}F^{\un g\ov a\ov b}-24D^{\un e}F^{\un g\ov b\ov d}D^{\un f}F^{\un d\ov a\ov c}+24D^{\un f}F^{\un e\ov b\ov c}D^{\un g}F^{\un d\ov a\ov d}\big)%
+G_{\un f}{}^{\ov a\un d}{}_{\ov c\un g}\big(-2F^{\un f\un g}{}_{\un h}D^{\un h}F^{\un e\ov b\ov c}-22G^{\un e\ov c\ov b\un f\un g}-16G^{\un f\ov b\ov c\un e\un g}+10G^{\un g\ov b\ov c\un f\un e}-20G^{\un e\ov b\un f\ov c\un g}+8G^{\un f\ov b\un e\ov c\un g}-16G^{\un f\ov b\un g\ov c\un e}-4G^{\un g\ov b\un e\ov c\un f}+4G^{\un g\ov b\un f\ov c\un e}+20G^{\un g\ov c\un f\ov b\un e}\big)+G_{\un f\ov c}{}^{\un d\ov a}{}_{\un g}\big(-12G^{\un g\ov c\ov b\un f\un e}+8G^{\un e\ov b\un f\ov c\un g}+40G^{\un e\ov b\un g\ov c\un f}-8G^{\un e\ov c\un f\ov b\un g}-16G^{\un f\ov b\un e\ov c\un g}+16G^{\un f\ov b\un g\ov c\un e}+8G^{\un f\ov c\un e\ov b\un g}-20G^{\un g\ov b\un e\ov c\un f}-16G^{\un g\ov b\un f\ov c\un e}-8G^{\un g\ov c\un e\ov b\un f}\big)+G_{\un f}{}^{\un d}{}_{\un g}\big(-4G^{\un f\ov a\ov b\un g\un e}+G^{\un g\ov a\ov b\un f\un e}-4G^{\un e\ov b\un f\ov a\un g}-6G^{\un f\ov a\un e\ov b\un g}+2G^{\un f\ov a\un g\ov b\un e}+4G^{\un f\ov b\un e\ov a\un g}-2G^{\un f\ov b\un g\ov a\un e}+3G^{\un g\ov a\un e\ov b\un f}-\tfrac{1}{2}G^{\un g\ov b\un e\ov a\un f}-G^{\un g\ov b\un f\ov a\un e}\big)+D_{\ov c}F_{\un f}{}^{\ov a}{}_{\ov d}\big(D^{\ov c}F^{\un d\ov d}{}_{\ov e}\{-12G^{\ov b\un e\ov e\un f}+24G^{\ov b\un f\ov e\un e}\}+D^{\un d}F_{\un g}{}^{\ov b\ov d}\{4\tilde G^{\ov c\un e\un f\un g}-4\tilde G^{\ov c\un f\un e\un g}\}+D_{\un g}F^{\un f\ov b\ov d}\{10G^{\ov c\un e\un d\un g}-12G^{\ov c\un g\un d\un e}\}+8D^{\ov c}F^{\un d\un e}{}_{\un g}G^{\ov b\un g\ov d\un f}+4D^{\un d}F^{\un e\ov d}{}_{\ov e}G^{\ov b\ov e\ov c\un f}-8D^{\un f}F_{\un g}{}^{\ov b\ov d}\tilde G^{\ov c\un d\un e\un g}\big)+G_{\un f\ov c\un g}{}^{\ov a\un e}\big(4G^{\un f\ov c\ov b\un g\un d}-4G^{\un d\ov b\un f\ov c\un g}+16G^{\un d\ov b\un g\ov c\un f}-16G^{\un d\ov c\un f\ov b\un g}+4G^{\un f\ov b\un d\ov c\un g}%
+4G^{\un f\ov b\un g\ov c\un d}-4G^{\un f\ov c\un g\ov b\un d}-4G^{\un g\ov b\un f\ov c\un d}+4G^{\un g\ov c\un f\ov b\un d}\big)+F^{\un e}{}_{\ov c\ov d}\big(D_{\un f}F_{\un g}{}^{\ov a\ov b}\{-G^{\un f\ov d\un g\ov c\un d}+G^{\un g\ov d\un f\ov c\un d}\}+G^{\ov b\ov c}{}_{\ov e\un f}\{20D^{\un d}D^{\ov e}F^{\un f\ov a\ov d}-12D^{\un f}D^{\ov e}F^{\un d\ov a\ov d}\}+G^{\ov c\ov d}{}_{\ov e\un f}\{2D^{\un d}D^{\ov e}F^{\un f\ov a\ov b}-2D^{\un f}D^{\ov e}F^{\un d\ov a\ov b}\}-8D_{\ov e}F^{\ov d\un d}{}_{\un f}G^{\ov c\ov b\ov a\ov e\un f}+4D^{\un d}D_{\un f}F_{\un g}{}^{\ov b\ov d}G^{\ov a\un f\ov c\un g}\big)+D_{\ov c}F_{\ov d}{}^{\un e}{}_{\un f}\big(F^{\un d\ov b}{}_{\ov e}\{4G^{\ov c\ov a\ov e\ov d\un f}+4G^{\ov d\ov a\ov e\ov c\un f}\}+D^{\ov c}F^{\ov d\un f}{}_{\un g}\{-2G^{\ov a\un d\ov b\un g}+2G^{\ov a\un g\ov b\un d}\}+8D^{\ov c}F^{\un d\ov d}{}_{\ov e}G^{\ov a\ov b\ov e\un f}+8D^{\ov d}F^{\un d\ov b}{}_{\ov e}G^{\ov a\ov e\ov c\un f}+4D^{\un d}F^{\ov c\un f}{}_{\un g}G^{\ov a\ov b\ov d\un g}-4D_{\ov e}F^{\un d\ov a\ov b}G^{\ov d\ov e\ov c\un f}\big)+G^{\ov b}{}_{\ov c\un f\ov d}{}^{\un e}\big(20G^{\ov a\ov c\un d\ov d\un f}-8G^{\ov a\ov c\un f\ov d\un d}-10G^{\ov a\ov d\un d\ov c\un f}+8G^{\ov a\ov d\un f\ov c\un d}+16\tilde G^{\ov d\ov c\un f\ov a\un d}-8G^{\un f\ov d\ov c\ov a\un d}+16G^{\un d\ov a\un f\ov d\ov c}-8G^{\un f\ov a\un d\ov d\ov c}\big)+G_{\ov c}{}^{\ov b}{}_{\un f\ov d}{}^{\un e}\big(-8G^{\ov c\ov a\un f\ov d\un d}+28G^{\ov c\ov d\un f\ov a\un d}+12\tilde G^{\ov a\ov d\un d\ov c\un f}-24\tilde G^{\ov a\ov d\un f\ov c\un d}-28G^{\un d\ov a\ov d\ov c\un f}-20G^{\un d\ov c\un f\ov a\ov d}+12G^{\un f\ov c\un d\ov a\ov d}\big)+G_{\ov c\un f}{}^{\un e}\big(2G^{\ov c\ov a\un f\ov b\un d}-2G^{\ov c\ov b\un f\ov a\un d}-2\tilde G^{\ov a\ov b\un d\ov c\un f}%
+4\tilde G^{\ov a\ov b\un f\ov c\un d}+2G^{\un d\ov a\ov b\ov c\un f}+2G^{\un d\ov c\un f\ov a\ov b}-2G^{\un f\ov c\un d\ov a\ov b}\big)+G^{\un d}{}_{\un f\un g}\big(4F^{\ov b\un g}{}_{\un h}D^{\un h}F^{\ov a\un e\un f}+3G^{\un f\ov a\ov b\un g\un e}-2G^{\un e\ov a\un f\ov b\un g}+5G^{\un f\ov a\un e\ov b\un g}-G^{\un f\ov a\un g\ov b\un e}-\tfrac{11}{2}G^{\un f\ov b\un e\ov a\un g}+G^{\un f\ov b\un g\ov a\un e}\big)+D^{\un d}F_{\un f\ov c\ov d}\big(D_{\un g}F^{\un e\ov c\ov d}\{2G^{\ov a\un f\ov b\un g}-G^{\ov a\un g\ov b\un f}\}+D_{\un g}F^{\un f\ov a\ov c}\{8G^{\ov b\un e\ov d\un g}-20G^{\ov b\un g\ov d\un e}\}-D^{\un e}F_{\un g}{}^{\ov c\ov d}G^{\ov a\un f\ov b\un g}+2D_{\un g}F^{\ov b\un e\un f}G^{\ov c\ov d\ov a\un g}\big)+G^{\ov b}{}_{\ov c}{}^{\un e}{}_{\ov d\un f}\big(-8G^{\ov a\ov c\un d\ov d\un f}+8G^{\ov a\ov d\un d\ov c\un f}-12\tilde G^{\ov d\ov c\un f\ov a\un d}+16G^{\un f\ov d\ov c\ov a\un d}-12G^{\un d\ov a\un f\ov d\ov c}+12G^{\un f\ov a\un d\ov d\ov c}\big)+G_{\ov c}{}^{\ov a\un e}{}_{\ov d\un f}\big(16G^{\ov c\ov b\un d\ov d\un f}-16G^{\ov c\ov b\un f\ov d\un d}-24\tilde G^{\ov d\ov b\un d\ov c\un f}-4G^{\un f\ov d\ov b\ov c\un d}+24G^{\un d\ov c\un f\ov d\ov b}-20G^{\un f\ov c\un d\ov d\ov b}\big)+G_{\ov c\ov d\un f}{}^{\ov b\un e}\big(-10G^{\ov c\ov d\un f\ov a\un d}-18\tilde G^{\ov a\ov d\un d\ov c\un f}+24\tilde G^{\ov a\ov d\un f\ov c\un d}+20G^{\un d\ov a\ov d\ov c\un f}+16G^{\un d\ov c\un f\ov a\ov d}-24G^{\un f\ov c\un d\ov a\ov d}\big)+G^{\un e\ov a}{}_{\un f\ov c\ov d}\big(8G^{\ov b\ov d\un d\ov c\un f}+4\tilde G^{\ov c\ov d\un f\ov b\un d}+2G^{\un d\ov c\ov d\ov b\un f}-4G^{\un f\ov c\ov d\ov b\un d}+G^{\un d\ov b\un f\ov c\ov d}-4G^{\un f\ov b\un d\ov c\ov d}\big)+G^{\un d\ov b}{}_{\un f\ov c\un g}\big(4G^{\un e\ov a\ov c\un f\un g}-2G^{\un e\ov a\un f\ov c\un g}%
+4G^{\un e\ov a\un g\ov c\un f}-4G^{\un e\ov c\un g\ov a\un f}+12G^{\un f\ov a\un e\ov c\un g}-8G^{\un f\ov c\un e\ov a\un g}\big)+F_{\un f\un g\un h}\big(G_{\ov c}{}^{\un h\un e\un g}\{8D^{\un d}D^{\ov c}F^{\un f\ov a\ov b}-4D^{\un f}D^{\ov c}F^{\un d\ov a\ov b}\}-4D_{\un i}F^{\un d\un e\un g}G^{\un f\ov b\un i\ov a\un h}-4D^{\un d}D^{\un e}F^{\un g\ov a}{}_{\ov c}G^{\ov b\un f\ov c\un h}+4D^{\un d}D^{\un f}F^{\un e\ov a}{}_{\ov c}G^{\ov b\un h\ov c\un g}\big)+D^{\un e}F_{\un f\ov c\ov d}\big(6D^{\ov c}F^{\un d\ov a}{}_{\ov e}G^{\ov b\ov e\ov d\un f}+20D^{\un d}F_{\un g}{}^{\ov a\ov d}G^{\ov b\un g\ov c\un f}-4D^{\un d}F_{\un g}{}^{\ov b\ov d}G^{\ov a\un g\ov c\un f}+12D_{\un g}F^{\un d\ov a\ov c}G^{\ov b\un g\ov d\un f}+2D_{\un g}F^{\un f\ov a\ov c}G^{\ov b\un g\ov d\un d}\big)+G^{\ov a}{}_{\ov c}{}^{\un e}{}_{\ov d\un f}\big(12G^{\ov b\ov c\un d\ov d\un f}-24G^{\ov b\ov c\un f\ov d\un d}-12G^{\ov b\ov d\un d\ov c\un f}+4G^{\ov b\ov d\un f\ov c\un d}-16\tilde G^{\ov d\ov c\un d\ov b\un f}\big)+G_{\ov c}{}^{\ov b\un e}{}_{\ov d\un f}\big(-12G^{\ov c\ov a\un d\ov d\un f}-22G^{\ov c\ov d\un f\ov a\un d}-18\tilde G^{\ov a\ov d\un d\ov c\un f}-2G^{\un f\ov a\ov d\ov c\un d}-22G^{\un f\ov c\un d\ov a\ov d}\big)+G_{\ov c\ov d\un f}{}^{\ov b\un d}\big(24\tilde G^{\ov a\ov d\un e\ov c\un f}-12\tilde G^{\ov a\ov d\un f\ov c\un e}-12G^{\un e\ov a\ov d\ov c\un f}-8G^{\un f\ov a\ov d\ov c\un e}-12G^{\un e\ov c\un f\ov a\ov d}\big)+G_{\un f\ov c}{}^{\ov a}{}_{\un g}{}^{\un d}\big(8G^{\un f\ov c\ov b\un g\un e}-4G^{\un g\ov c\ov b\un f\un e}-8G^{\un e\ov c\un f\ov b\un g}+16G^{\un f\ov c\un e\ov b\un g}-12G^{\un g\ov b\un f\ov c\un e}\big)+G^{\un d\ov a}{}_{\un f\ov c\ov d}\big(-6\tilde G^{\ov c\ov d\un f\ov b\un e}-6G^{\un e\ov c\ov d\ov b\un f}+6G^{\un f\ov c\ov d\ov b\un e}-3G^{\un e\ov b\un f\ov c\ov d}%
+6G^{\un f\ov b\un e\ov c\ov d}\big)+G^{\un d\ov a}{}_{\un f\ov c\un g}\big(8G^{\un f\ov b\ov c\un e\un g}+14G^{\un e\ov b\un f\ov c\un g}-28G^{\un e\ov b\un g\ov c\un f}+8G^{\un f\ov b\un g\ov c\un e}+28G^{\un g\ov b\un e\ov c\un f}\big)+G^{\un d}{}_{\ov c\un f}{}^{\ov b}{}_{\un g}\big(-8G^{\un e\ov a\ov c\un f\un g}+16G^{\un f\ov c\ov a\un e\un g}-4G^{\un g\ov a\ov c\un e\un f}+8G^{\un e\ov a\un f\ov c\un g}-4G^{\un g\ov a\un f\ov c\un e}\big)+G_{\un f}{}^{\un e}{}_{\un g}\big(2G^{\un d\ov a\ov b\un f\un g}+2G^{\un d\ov a\un g\ov b\un f}+4G^{\un d\ov b\un f\ov a\un g}-2G^{\un d\ov b\un g\ov a\un f}+G^{\un g\ov b\un f\ov a\un d}\big)+F^{\ov b}{}_{\un f\un g}\big(G_{\ov c}{}^{\un e}{}_{\ov d}{}^{\un f}\{-16D^{\un d}D^{\ov a}F^{\un g\ov c\ov d}+8D^{\un g}D^{\ov a}F^{\un d\ov c\ov d}\}-8D^{\ov a}F^{\un d}{}_{\ov c\ov d}G^{\un g\ov c\un e\ov d\un f}+4D^{\un d}F^{\ov a\un e}{}_{\un h}G^{\un g\un h\un f}\big)+F^{\un d\ov b}{}_{\ov c}\big(D_{\un f}F^{\un e}{}_{\un g\un h}\{-4G^{\un f\ov c\un g\ov a\un h}+4G^{\un g\ov c\un f\ov a\un h}\}+D_{\un f}D_{\ov d}F_{\un g}{}^{\ov a\ov c}\{-12G^{\ov d\un f\un e\un g}+8G^{\ov d\un g\un e\un f}\}\big)+F^{\un d}{}_{\ov c\ov d}\big(G^{\ov a\ov b}{}_{\ov e\un f}\{2D^{\un e}D^{\ov e}F^{\un f\ov c\ov d}-2D^{\un f}D^{\ov e}F^{\un e\ov c\ov d}\}+4D_{\un f}F_{\un g}{}^{\ov a\ov b}G^{\un f\ov c\ov d\un g\un e}+4D^{\un e}D_{\ov e}F_{\un f}{}^{\ov a\ov d}G^{\ov b\ov c\ov e\un f}\big)+D_{\un f}F_{\un g}{}^{\ov b}{}_{\ov c}\big(D^{\un d}F^{\un e\un g}{}_{\un h}\{-8G^{\ov a\un f\ov c\un h}+8G^{\ov a\un h\ov c\un f}\}-4D^{\un d}F^{\un e\ov c}{}_{\ov d}G^{\ov a\un f\ov d\un g}+\tfrac{9}{2}D^{\un d}F^{\un g\ov a\ov c}G^{\un e\un f}\big)+G_{\ov c}{}^{\ov b}{}_{\un f\ov d}{}^{\un d}\big(-12G^{\ov c\ov d\un f\ov a\un e}-4G^{\un e\ov a\ov d\ov c\un f}-4G^{\un e\ov c\un f\ov a\ov d}%
+24G^{\un f\ov c\un e\ov a\ov d}\big)+G_{\ov c\ov d}{}^{\un d\ov a}{}_{\un f}\big(-24\tilde G^{\ov d\ov b\un e\ov c\un f}+24\tilde G^{\ov d\ov b\un f\ov c\un e}+4G^{\un e\ov d\ov b\ov c\un f}+20G^{\un e\ov c\un f\ov d\ov b}\big)+\tilde G_{\ov c}{}^{\ov a\un d}{}_{\ov d\un f}\big(-8\tilde G^{\ov c\ov b\un e\ov d\un f}+18G^{\un e\ov c\ov b\ov d\un f}+14G^{\un e\ov d\un f\ov c\ov b}-8G^{\un f\ov d\un e\ov c\ov b}\big)+\tilde G_{\ov c\ov d}{}^{\un e\ov b}{}_{\un f}\big(16G^{\ov a\ov d\un d\ov c\un f}+8\tilde G^{\ov c\ov d\un f\ov a\un d}-4G^{\un f\ov c\ov d\ov a\un d}-4G^{\un f\ov a\un d\ov c\ov d}\big)+G_{\ov c}{}^{\un e}{}_{\un f}\big(-2G^{\ov c\ov a\un d\ov b\un f}-2G^{\un d\ov a\ov b\ov c\un f}+8G^{\un d\ov a\ov c\ov b\un f}-8G^{\un d\ov a\un f\ov b\ov c}\big)+G_{\un f}{}^{\ov a\un e}{}_{\ov c\un g}\big(-8G^{\un f\ov b\un d\ov c\un g}+8G^{\un f\ov b\un g\ov c\un d}-8G^{\un g\ov b\un f\ov c\un d}-24G^{\un g\ov c\un f\ov b\un d}\big)+G^{\un e}{}_{\un f\un g}\big(-2G^{\un g\ov b\ov a\un f\un d}+4G^{\un d\ov a\un f\ov b\un g}+2G^{\un g\ov a\un f\ov b\un d}-2G^{\un g\ov b\un f\ov a\un d}\big)+G_{\un f\un g}{}^{\un d}\big(2G^{\un g\ov a\ov b\un f\un e}-2G^{\un e\ov b\un g\ov a\un f}-2G^{\un f\ov b\un g\ov a\un e}+2G^{\un g\ov b\un f\ov a\un e}\big)+D_{\un f}F^{\un e}{}_{\ov c\ov d}\big(10D^{\ov d}F^{\un d\ov a}{}_{\ov e}G^{\ov b\ov e\ov c\un f}-16D^{\un d}F_{\un g}{}^{\ov a\ov d}G^{\ov b\un g\ov c\un f}+4D^{\un d}F_{\un g}{}^{\ov b\ov d}G^{\ov a\un f\ov c\un g}\big)+G_{\ov c\ov d\ov e\un f}\big(-4F^{\ov b\un d\un f}D^{\ov a}D^{\ov e}F^{\un e\ov c\ov d}+2F^{\ov b\un e\un f}D^{\ov a}D^{\ov e}F^{\un d\ov c\ov d}-6D^{\ov a}F^{\un d\ov c\ov d}D^{\un f}F^{\un e\ov b\ov e}\big)+G_{\ov c}{}^{\ov a\un d}{}_{\ov d\un f}\big(-12\tilde G^{\ov d\ov b\un f\ov c\un e}-2G^{\un e\ov d\ov b\ov c\un f}%
-22G^{\un e\ov c\un f\ov d\ov b}\big)+\tilde G_{\ov c}{}^{\ov a\un e}{}_{\ov d\un f}\big(12\tilde G^{\ov c\ov b\un d\ov d\un f}-12G^{\un d\ov c\ov b\ov d\un f}-12G^{\un d\ov d\un f\ov c\ov b}\big)+\tilde G_{\ov c\ov d\un f}{}^{\ov a\un e}\big(16G^{\ov b\ov d\un d\ov c\un f}-8G^{\ov b\ov d\un f\ov c\un d}+4\tilde G^{\ov c\ov d\un f\ov b\un d}\big)+\tilde G_{\ov c\ov d\un f}{}^{\ov b\un e}\big(-3\tilde G^{\ov c\ov d\un f\ov a\un d}+6G^{\un f\ov c\ov d\ov a\un d}+6G^{\un f\ov a\un d\ov c\ov d}\big)+G^{\un e\ov b}{}_{\ov c\ov d\un f}\big(-10G^{\un d\ov a\ov c\ov d\un f}-16G^{\un d\ov d\un f\ov a\ov c}+24G^{\un f\ov d\un d\ov a\ov c}\big)+G^{\un d}{}_{\ov c\un f}{}^{\ov a}{}_{\un g}\big(-8G^{\un e\ov c\ov b\un f\un g}-8G^{\un e\ov b\un f\ov c\un g}-12G^{\un e\ov b\un g\ov c\un f}\big)+G_{\un f\ov c}{}^{\un e\ov a}{}_{\un g}\big(8G^{\un f\ov c\un g\ov b\un d}+8G^{\un g\ov b\un d\ov c\un f}-24G^{\un g\ov c\un f\ov b\un d}\big)+F^{\un d}{}_{\un f\un g}\big(16D_{\ov c}F^{\un e\ov a}{}_{\ov d}G^{\ov c\ov d\un f\ov b\un g}-4D^{\un f}D_{\ov c}F_{\un h}{}^{\ov a\ov b}G^{\ov c\un h\un e\un g}\big)+D_{\un f}F^{\un d\un e}{}_{\un g}G^{\ov a}{}_{\un h}{}^{\ov b}{}_{\un i}\{2D^{\un f}F^{\un g\un h\un i}-2D^{\un g}F^{\un f\un h\un i}\}+D^{\un d}D_{\un f}F_{\un g\ov c\ov d}\big(-2F^{\ov a\un e\un g}G^{\ov c\ov d\ov b\un f}+F^{\ov b\un e\un g}G^{\ov c\ov d\ov a\un f}\big)+G^{\ov a}{}_{\ov c\ov d\ov e}{}^{\un d}\big(G^{\ov b\ov c\ov d\ov e\un e}+2G^{\ov e\ov c\ov d\ov b\un e}\big)+G^{\ov a}{}_{\ov c\ov d\ov e}{}^{\un e}\big(-2G^{\ov b\ov c\ov d\ov e\un d}-4G^{\ov e\ov c\ov d\ov b\un d}\big)+G_{\ov c\ov d}{}^{\un e\ov b}{}_{\un f}\big(-32G^{\ov c\ov a\un f\ov d\un d}+28G^{\ov c\ov d\un f\ov a\un d}\big)+\tilde G^{\ov b}{}_{\ov c\un f\ov d}{}^{\un e}\big(-16G^{\un d\ov d\un f\ov a\ov c}+16G^{\un f\ov d\un d\ov a\ov c}\big)%
+G_{\ov c}{}^{\un d}{}_{\un f}\big(4G^{\ov c\ov a\un e\ov b\un f}-4G^{\un f\ov a\ov b\ov c\un e}\big)+G^{\un e\ov a}{}_{\ov c\ov d\un f}\big(-2G^{\un d\ov c\ov b\ov d\un f}-4G^{\un d\ov d\un f\ov c\ov b}\big)+G_{\un f\ov c\ov d}{}^{\ov b\un e}\big(-2G^{\un f\ov c\ov d\ov a\un d}-4G^{\un f\ov a\un d\ov c\ov d}\big)+G_{\un f\ov c}{}^{\ov a}{}_{\un g}{}^{\un e}\big(-4G^{\un g\ov b\un f\ov c\un d}-4G^{\un g\ov c\un f\ov b\un d}\big)+G_{\un f\ov c}{}^{\ov b}{}_{\un g}{}^{\un d}\big(8G^{\un e\ov a\un g\ov c\un f}+16G^{\un f\ov a\un g\ov c\un e}\big)+G_{\un f}{}^{\ov a}{}_{\un g\ov c}{}^{\un d}\big(4G^{\un f\ov b\un g\ov c\un e}-4G^{\un g\ov b\un f\ov c\un e}\big)+G_{\un f}{}^{\ov b}{}_{\un g}{}^{\ov a\un d}\big(2G^{\un f\un g\un e}-2G^{\un g\un f\un e}\big)-6F^{\ov a\un d}{}_{\un f}D_{\un g}F^{\un e\ov b}{}_{\ov c}G^{\ov c\un g\un f}-F^{\ov a}{}_{\un f\un g}D^{\un d}D^{\un e}F^{\un f}{}_{\ov c\ov d}G^{\ov c\ov d\ov b\un g}+24F^{\ov b\un d}{}_{\un f}D^{\ov a}F_{\un g\ov c\ov d}G^{\un g\ov c\un e\ov d\un f}-\tfrac{3}{2}D^{\un d}F_{\un f}{}^{\ov b}{}_{\ov c}D_{\un g}F^{\un f\ov a\ov c}G^{\un e\un g}+2G_{\ov c\ov d\ov e}{}^{\ov a\un d}G^{\ov c\ov d\ov e\ov b\un e}-4G_{\ov c\ov d\ov e}{}^{\ov a\un e}G^{\ov c\ov d\ov e\ov b\un d}-4G_{\ov c\ov d\un f}{}^{\ov a\un d}G^{\un f\ov d\ov b\ov c\un e}-\tfrac{1}{2}G^{\ov a\un d}{}_{\un f}G^{\ov b\un e\un f}+G^{\ov a\un e}{}_{\un f}G^{\ov b\un d\un f}+G^{\un d}{}_{\ov c\ov d}{}^{\ov b}{}_{\un f}G^{\un e\ov c\ov d\ov a\un f}-20G^{\un d\ov a}{}_{\ov c\un f\un g}G^{\un e\ov b\un f\ov c\un g}-8G_{\un f\ov c}{}^{\ov a\un e}{}_{\un g}G^{\un f\ov c\un d\ov b\un g}-6G^{\un d}{}_{\ov c\un f}{}^{\ov a}{}_{\ov d}G^{\un e\ov c\un f\ov b\ov d}-2G^{\un d}{}_{\ov c\un f\ov d}{}^{\ov b}G^{\un e\ov c\un f\ov a\ov d}-2G_{\un f}{}^{\ov a\un d}{}_{\ov c\ov d}G^{\un f\ov b\un e\ov c\ov d}%
-8G^{\un e\ov a}{}_{\un f\ov c\un g}G^{\un g\ov b\un d\ov c\un f}\big]$\allowbreak\ 
$+F_{\un d\ov a\ov b}\big[F_{\un e\ov c\ov d}\big(D^{\ov b}F_{\ov e}{}^{\un e}{}_{\un f}\{F^{\ov a\un d}{}_{\un g}\big[2G^{\un f\ov c\ov d\ov e\un g}+2G^{\un f\ov e\un g\ov c\ov d}\big]+G^{\ov c\ov d\ov e}{}_{\un g}\big[-2D^{\un d}F^{\ov a\un f\un g}+2D^{\un f}F^{\ov a\un d\un g}\big]-2F^{\ov e\un f}{}_{\un g}\tilde G^{\ov c\ov d\un g\ov a\un d}\}+G_{\un f}{}^{\ov b\ov c}{}_{\un g}{}^{\un e}\{8G^{\un f\ov a\ov d\un g\un d}+16G^{\un d\ov a\un f\ov d\un g}+8G^{\un d\ov d\un f\ov a\un g}-16G^{\un f\ov d\un d\ov a\un g}-8G^{\un g\ov d\un f\ov a\un d}\}+G_{\ov e}{}^{\ov c}{}_{\un f}{}^{\ov b\un d}\{-6\tilde G^{\ov a\ov d\un e\ov e\un f}+12\tilde G^{\ov a\ov d\un f\ov e\un e}+16G^{\un e\ov a\ov d\ov e\un f}+12G^{\un e\ov e\un f\ov a\ov d}\}+G^{\un e\ov a}{}_{\un f}{}^{\ov c}{}_{\ov e}\{8\tilde G^{\ov d\ov e\un f\ov b\un d}-4G^{\un f\ov d\ov e\ov b\un d}+8G^{\un d\ov b\un f\ov d\ov e}-4G^{\un f\ov b\un d\ov d\ov e}\}+G^{\un d\ov b}{}_{\un f}{}^{\ov c}{}_{\un g}\{24G^{\un e\ov a\ov d\un g\un f}-16G^{\un e\ov d\un f\ov a\un g}+8G^{\un e\ov d\un g\ov a\un f}-8G^{\un g\ov d\un f\ov a\un e}\}+G_{\un f}{}^{\ov c}{}_{\un g}{}^{\ov b\un d}\{8G^{\un f\ov a\ov d\un g\un e}-12G^{\un e\ov d\un f\ov a\un g}+12G^{\un e\ov d\un g\ov a\un f}+2G^{\un f\ov d\un e\ov a\un g}\}+D_{\ov e}F^{\ov b\un e}{}_{\un f}\{2F^{\ov a\un d}{}_{\un g}\tilde G^{\ov c\ov d\un g\ov e\un f}-2F^{\ov e\un f}{}_{\un g}G^{\un d\ov a\un g\ov c\ov d}-2F^{\un d\ov a}{}_{\ov f}G^{\ov f\ov c\ov d\ov e\un f}\}+\tilde G^{\ov a\ov d\un e}{}_{\ov e\un f}\{4\tilde G^{\ov b\ov c\un d\ov e\un f}+6G^{\un d\ov b\ov c\ov e\un f}+2G^{\un d\ov e\un f\ov b\ov c}\}+D^{\ov b}F^{\ov c\un e}{}_{\un f}\{-2F^{\un f}{}_{\ov e\ov f}G^{\ov d\ov e\ov f\ov a\un d}-2D^{\ov a}F^{\ov d\un d}{}_{\un g}G^{\un f\un g}\}+G_{\ov e}{}^{\ov c\un e\ov d}{}_{\un f}\{-2G^{\ov e\ov a\un d\ov b\un f}%
+8G^{\un d\ov e\ov a\ov b\un f}\}+\tilde G^{\ov c\ov d}{}_{\un f\ov e}{}^{\un d}\{-8G^{\un f\ov a\un e\ov b\ov e}-G^{\un f\ov e\un e\ov a\ov b}\}+G^{\un d\ov b\ov c}{}_{\ov e\un f}\{-8G^{\un e\ov a\ov d\ov e\un f}-12G^{\un e\ov e\un f\ov a\ov d}\}+G_{\un f}{}^{\ov c\ov d}{}_{\ov e}{}^{\un d}\{G^{\un f\ov a\ov b\ov e\un e}+2G^{\un f\ov e\un e\ov a\ov b}\}+G_{\un f}{}^{\ov c\ov d}{}_{\un g}{}^{\un e}\{-2G^{\un d\ov a\un f\ov b\un g}-2G^{\un d\ov a\un g\ov b\un f}\}+G_{\un f}{}^{\ov d\ov b}{}_{\un g}{}^{\un e}\{4G^{\un g\ov c\ov a\un f\un d}+12G^{\un g\ov c\un d\ov a\un f}\}+G^{\un d}{}_{\ov e\un f}{}^{\ov a\ov d}\{-16\tilde G^{\ov b\ov c\un f\ov e\un e}+16G^{\un f\ov e\un e\ov b\ov c}\}+G_{\un f}{}^{\ov b}{}_{\un g}{}^{\ov a\un e}\{-4G^{\un d\ov d\un f\ov c\un g}+2G^{\un f\ov d\un d\ov c\un g}\}+2F^{\ov a\un d}{}_{\un f}D^{\ov b}D_{\ov e}F_{\un g}{}^{\ov c\ov d}G^{\ov e\un g\un e\un f}-F^{\ov b\un d}{}_{\un f}D_{\un g}D_{\un h}F^{\un f\ov c\ov d}G^{\ov a\un h\un e\un g}+2F_{\ov e\un f\un g}D^{\ov e}D^{\ov b}F^{\un g\ov c\ov d}G^{\ov a\un d\un e\un f}+\tfrac{1}{2}G_{\ov e}{}^{\ov a\ov b}{}_{\ov f}{}^{\un d}G^{\ov e\ov c\ov d\ov f\un e}-4\tilde G^{\ov d}{}_{\ov e\un f}{}^{\ov b\un d}G^{\un f\ov a\un e\ov c\ov e}-4G^{\ov d\un e}{}_{\un f}G^{\un d\ov a\un f\ov b\ov c}-8G^{\un e\ov a\ov d}{}_{\un f\un g}G^{\un g\ov b\un d\ov c\un f}+2G_{\un f}{}^{\ov a\ov b}{}_{\un g}{}^{\un e}G^{\un g\ov d\un f\ov c\un d}-2G_{\un f}{}^{\ov a\ov c}{}_{\un g}{}^{\un e}G^{\un g\ov b\un d\ov d\un f}+G_{\un f}{}^{\ov c\ov d}{}_{\un g}{}^{\un d}G^{\un f\ov b\un e\ov a\un g}+4G^{\un d\ov a}{}_{\un f\ov e}{}^{\ov d}G^{\un f\ov b\un e\ov e\ov c}-4G^{\un d}{}_{\ov e\un f}{}^{\ov b\ov c}G^{\un e\ov e\un f\ov a\ov d}-4G_{\un f\ov e}{}^{\un d\ov a\ov d}G^{\un f\ov e\un e\ov b\ov c}\big)+F_{\ov c\un e\un f}\big(G_{\un g\ov d}{}^{\un d\ov a\un e}\{28G^{\ov c\ov b\un f\ov d\un g}%
+16\tilde G^{\ov d\ov b\un g\ov c\un f}+12G^{\un f\ov d\ov b\ov c\un g}-12G^{\un g\ov d\ov b\ov c\un f}+12G^{\un f\ov c\un g\ov d\ov b}-12G^{\un g\ov c\un f\ov d\ov b}\}+G^{\un d\ov b}{}_{\un g\ov d}{}^{\un e}\{-12G^{\ov c\ov d\un f\ov a\un g}+12\tilde G^{\ov d\ov a\un g\ov c\un f}-8G^{\un g\ov d\ov a\ov c\un f}-24G^{\un f\ov c\un g\ov a\ov d}-8G^{\un g\ov c\un f\ov d\ov a}\}+G_{\ov d}{}^{\ov b}{}_{\ov e}{}^{\ov c\un f}\{8G^{\ov d\ov a\un d\ov e\un e}-8\tilde G^{\ov a\ov e\un e\ov d\un d}-4G^{\un d\ov a\ov e\ov d\un e}-4G^{\un d\ov d\un e\ov a\ov e}\}+G^{\un e}{}_{\un g}\{F^{\un d\un g}{}_{\un h}\big[D^{\un f}D^{\ov c}F^{\un h\ov a\ov b}-D^{\un h}D^{\ov c}F^{\un f\ov a\ov b}\big]+2D^{\ov a}F^{\un d\ov c}{}_{\ov d}D^{\ov b}F^{\ov d\un f\un g}-2D_{\ov d}F^{\ov b\un f\un g}D^{\ov d}F^{\un d\ov a\ov c}\}+G^{\un d}{}_{\un g}{}^{\un e}\{-\tilde G^{\ov a\ov b\un g\ov c\un f}+G^{\un g\ov a\ov b\ov c\un f}-G^{\un f\ov c\un g\ov a\ov b}+G^{\un g\ov c\un f\ov a\ov b}\}+F_{\ov d}{}^{\un e}{}_{\un g}\{-4D^{\ov c}F^{\ov d\un f}{}_{\un h}G^{\un d\ov a\un h\ov b\un g}+4D^{\ov c}F^{\un f\ov d}{}_{\ov e}G^{\ov e\ov a\un d\ov b\un g}+4D^{\ov d}F^{\un d\ov b}{}_{\ov e}G^{\ov c\ov e\un f\ov a\un g}\}+G^{\ov c\ov b}{}_{\ov d\ov e}{}^{\un f}\{4G^{\ov e\ov a\un d\ov d\un e}-4G^{\un d\ov a\ov d\ov e\un e}-4G^{\un d\ov e\un e\ov a\ov d}\}+G^{\un e\ov b\un d}{}_{\ov d\un g}\{-2\tilde G^{\ov a\ov d\un g\ov c\un f}+2G^{\un g\ov a\ov d\ov c\un f}+2G^{\un g\ov c\un f\ov a\ov d}\}+G_{\un g}{}^{\ov b\un d}{}_{\ov d}{}^{\un e}\{4\tilde G^{\ov a\ov d\un g\ov c\un f}+2G^{\un f\ov a\ov d\ov c\un g}+6G^{\un f\ov c\un g\ov a\ov d}\}+D^{\un e}F^{\un d\ov b}{}_{\ov d}G^{\ov a\ov d}{}_{\ov e\un g}\big[-2D^{\un f}F^{\un g\ov c\ov e}+2D^{\un g}F^{\un f\ov c\ov e}\big]+G^{\ov a\ov b}{}_{\ov d}{}^{\un e}\{-2D^{\ov c}F_{\ov e}{}^{\un d}{}_{\un g}D^{\un f}F^{\un g\ov d\ov e}%
-2D^{\un f}F_{\un g}{}^{\ov c}{}_{\ov e}D^{\ov e}F^{\ov d\un d\un g}\}+G^{\ov c}{}_{\un g}{}^{\un e}\{2G^{\un d\ov a\un g\ov b\un f}+G^{\un g\ov b\un d\ov a\un f}\}+G^{\un d}{}_{\ov d\un g}{}^{\ov b\un e}\{-12G^{\un g\ov d\ov a\ov c\un f}-8G^{\un g\ov c\un f\ov d\ov a}\}+G^{\un f\ov b}{}_{\un g\ov d}{}^{\un e}\{-24G^{\ov c\ov d\un d\ov a\un g}-16G^{\un g\ov c\un d\ov d\ov a}\}+2F^{\ov c\un f}{}_{\un g}D_{\un h}D_{\ov d}F^{\un e\ov a\ov b}G^{\ov d\un h\un d\un g}+2F_{\ov d\un g\un h}D^{\un f}D^{\ov c}F^{\un g\ov a\ov b}G^{\ov d\un h\un d\un e}-2G^{\ov b}{}_{\ov d\ov e}{}^{\ov c\un f}G^{\un d\ov a\un e\ov d\ov e}+4G^{\ov c}{}_{\ov d\ov e}{}^{\ov b\un f}\tilde G^{\ov d\ov e\un d\ov a\un e}+2G_{\ov d}{}^{\ov a\ov b}{}_{\ov e}{}^{\un d}G^{\ov c\ov d\un f\ov e\un e}-16G_{\ov d\ov e}{}^{\ov a\ov c\un f}G^{\ov d\ov e\un d\ov b\un e}-2G^{\ov c\ov b\un f}{}_{\ov d\un g}G^{\un e\ov a\un d\ov d\un g}+2G^{\ov c\un f}{}_{\un g}G^{\un d\ov a\un g\ov b\un e}+2G^{\ov c}{}_{\un g}{}^{\un d}G^{\un f\ov b\un g\ov a\un e}+G_{\un g}{}^{\ov a\ov b\ov c\un d}G^{\un f\un g\un e}+16G^{\un d\ov c}{}_{\un g\ov d}{}^{\ov b}G^{\un f\ov d\un g\ov a\un e}\big)+D_{\un e}F_{\un f\ov c\ov d}\big(G^{\ov a}{}_{\ov e}{}^{\ov c\un d}\{4\tilde G^{\ov b\ov e\un e\ov d\un f}-8\tilde G^{\ov b\ov e\un f\ov d\un e}-4G^{\un e\ov b\ov e\ov d\un f}+4G^{\un f\ov b\ov e\ov d\un e}-4G^{\un e\ov d\un f\ov b\ov e}+4G^{\un f\ov d\un e\ov b\ov e}\}+G^{\ov d\un f\un d}{}_{\un g}\{-6\tilde G^{\ov a\ov b\un g\ov c\un e}-4G^{\un e\ov a\ov b\ov c\un g}+6G^{\un g\ov a\ov b\ov c\un e}-4G^{\un e\ov c\un g\ov a\ov b}+6G^{\un g\ov c\un e\ov a\ov b}\}+G^{\ov a}{}_{\ov e}{}^{\ov c\un e}\{10G^{\ov d\ov b\un d\ov e\un f}+16G^{\ov d\ov e\un f\ov b\un d}-16G^{\un d\ov b\ov e\ov d\un f}\}+G^{\ov a\un e\un f}{}_{\un g}\{6\tilde G^{\ov c\ov d\un g\ov b\un d}%
-6G^{\un g\ov c\ov d\ov b\un d}-6G^{\un g\ov b\un d\ov c\ov d}\}+G^{\ov c\un e\un d}{}_{\un g}\{-6\tilde G^{\ov a\ov b\un g\ov d\un f}+6G^{\un g\ov a\ov b\ov d\un f}+6G^{\un g\ov d\un f\ov a\ov b}\}+G^{\ov a}{}_{\ov e}{}^{\ov d\un f}\{6G^{\ov c\ov b\un d\ov e\un e}-16G^{\ov c\ov b\un e\ov e\un d}\}+G^{\ov b}{}_{\ov e}{}^{\ov c\un e}\{16G^{\ov d\ov a\un f\ov e\un d}+20G^{\ov d\ov e\un d\ov a\un f}\}+G^{\ov b\un d\un f}{}_{\un g}\{-2G^{\un e\ov a\un g\ov c\ov d}+2G^{\un g\ov a\un e\ov c\ov d}\}+G^{\ov c}{}_{\un g}{}^{\un d\un e}\{-2G^{\un g\ov a\ov b\ov d\un f}-2G^{\un g\ov d\un f\ov a\ov b}\}+G^{\ov d\un e\un d}{}_{\un g}\{6G^{\un f\ov a\ov b\ov c\un g}+6G^{\un f\ov c\un g\ov a\ov b}\}+\tilde G^{\ov d\un d\un e}{}_{\un g}\{2\tilde G^{\ov a\ov b\un g\ov c\un f}+2G^{\un f\ov c\un g\ov a\ov b}\}+G^{\ov a\ov b\ov c\un e}G^{\ov d\un f\un d}+G^{\ov a\ov b\ov d\un f}G^{\ov c\un e\un d}+4G^{\ov a\ov b}{}_{\ov e}{}^{\un e}G^{\un f\ov c\ov e\ov d\un d}-G^{\ov a\ov b}{}_{\ov e}{}^{\un f}\tilde G^{\ov c\ov d\un e\ov e\un d}+12G^{\ov b}{}_{\ov e}{}^{\ov d\un f}G^{\ov c\ov e\un d\ov a\un e}+4G^{\ov c\ov d}{}_{\ov e}{}^{\un e}G^{\un d\ov e\ov a\ov b\un f}+2G^{\ov c\ov d}{}_{\ov e}{}^{\un f}G^{\ov e\ov a\un d\ov b\un e}+4G^{\ov c\ov a\un d\ov b}{}_{\un g}G^{\ov d\un f\un e\un g}-2G^{\ov c\ov b\un e\ov a}{}_{\un g}\tilde G^{\ov d\un f\un d\un g}-2G^{\ov d\ov b\un f\ov a}{}_{\un g}\tilde G^{\ov c\un e\un d\un g}\big)+F^{\un d}{}_{\un e\un f}\big(G_{\un g\ov c\un h}{}^{\ov a\un f}\{-4G^{\un g\ov c\ov b\un h\un e}+4G^{\un e\ov b\un g\ov c\un h}-12G^{\un e\ov b\un h\ov c\un g}-4G^{\un g\ov b\un h\ov c\un e}+4G^{\un g\ov c\un h\ov b\un e}+4G^{\un h\ov b\un g\ov c\un e}-4G^{\un h\ov c\un g\ov b\un e}\}+G_{\ov c\ov d\un g}{}^{\ov a\un f}\{8G^{\ov c\ov b\un g\ov d\un e}+16\tilde G^{\ov d\ov b\un e\ov c\un g}%
-8\tilde G^{\ov d\ov b\un g\ov c\un e}-8G^{\un e\ov d\ov b\ov c\un g}-8G^{\un e\ov c\un g\ov d\ov b}+16G^{\un g\ov c\un e\ov d\ov b}\}+G_{\ov c}{}^{\ov a\un f}{}_{\ov d\un g}\{-8G^{\ov c\ov b\un e\ov d\un g}+16\tilde G^{\ov d\ov b\un e\ov c\un g}-4\tilde G^{\ov d\ov b\un g\ov c\un e}-16G^{\un e\ov c\un g\ov d\ov b}+12G^{\un g\ov c\un e\ov d\ov b}\}+G_{\ov c\un g}{}^{\un f}\{\tilde G^{\ov a\ov b\un e\ov c\un g}-\tilde G^{\ov a\ov b\un g\ov c\un e}-G^{\un e\ov a\ov b\ov c\un g}-G^{\un e\ov c\un g\ov a\ov b}+G^{\un g\ov c\un e\ov a\ov b}\}+\tilde G_{\ov c}{}^{\ov a\un f}{}_{\ov d\un g}\{-8\tilde G^{\ov c\ov b\un e\ov d\un g}+8G^{\un e\ov c\ov b\ov d\un g}+8G^{\un e\ov d\un g\ov c\ov b}-12G^{\un g\ov d\un e\ov c\ov b}\}+G_{\un g}{}^{\ov b}{}_{\un h}{}^{\ov a\un f}\{-\tfrac{1}{2}G^{\un e\un g\un h}+G^{\un g\un h\un e}+\tfrac{3}{2}G^{\un h\un e\un g}-G^{\un h\un g\un e}\}+G_{\un g\ov c}{}^{\un f\ov b}{}_{\ov d}\{-4G^{\un e\ov a\ov d\ov c\un g}-4G^{\un e\ov c\un g\ov a\ov d}+4G^{\un g\ov c\un e\ov a\ov d}\}+G_{\un g}{}^{\ov b\un f}{}_{\ov c\ov d}\{-2G^{\un e\ov a\un g\ov c\ov d}+2G^{\un g\ov a\un e\ov c\ov d}\}+G_{\un g}{}^{\un f}{}_{\un h}\{-\tfrac{1}{2}G^{\un e\ov a\ov b\un g\un h}+\tfrac{1}{2}G^{\un g\ov a\ov b\un e\un h}\}+4\tilde G_{\ov c\ov d}{}^{\un e\ov b}{}_{\un g}\tilde G^{\ov c\ov d\un g\ov a\un f}-4G_{\un g\ov c}{}^{\ov a}{}_{\un h}{}^{\un e}G^{\un h\ov c\un g\ov b\un f}-2G^{\un e\ov b}{}_{\un g}{}^{\ov a}{}_{\un h}G^{\un g\un h\un f}\big)+G_{\ov c\un e\un f\un g}\big(D^{\un f}F^{\un d\ov b}{}_{\ov d}\{-4G^{\ov c\ov d\un g\ov a\un e}+2\tilde G^{\ov a\ov d\un g\ov c\un e}-2G^{\un g\ov a\ov d\ov c\un e}+2G^{\un e\ov c\un g\ov a\ov d}-2G^{\un g\ov c\un e\ov a\ov d}\}+D^{\ov c}F_{\ov d}{}^{\un d\un g}\{4\tilde G^{\ov a\ov b\un e\ov d\un f}-4\tilde G^{\ov a\ov b\un f\ov d\un e}%
-2G^{\un e\ov a\ov b\ov d\un f}-2G^{\un e\ov d\un f\ov a\ov b}\}+D^{\un d}F^{\un f\ov a}{}_{\ov d}\{-24\tilde G^{\ov b\ov d\un e\ov c\un g}+12\tilde G^{\ov b\ov d\un g\ov c\un e}-8G^{\un g\ov b\ov d\ov c\un e}-8G^{\un g\ov c\un e\ov b\ov d}\}+D^{\ov c}F_{\ov d}{}^{\un d\un e}\{-8G^{\ov d\ov b\un f\ov a\un g}-4\tilde G^{\ov a\ov b\un g\ov d\un f}\}+D^{\ov c}D_{\ov d}F^{\un g\ov a\ov b}\{-4G^{\ov d\un e\un d\un f}+4G^{\ov d\un f\un d\un e}\}+D_{\un h}D^{\un e}F^{\un f\ov a\ov b}\{-2G^{\ov c\un g\un d\un h}+G^{\ov c\un h\un d\un g}\}+G^{\ov a}{}_{\ov d}{}^{\ov c\un g}\{8D^{\un e}D^{\un d}F^{\un f\ov b\ov d}-2D^{\un e}D^{\un f}F^{\un d\ov b\ov d}\}+G^{\un d\un f}\{D^{\un e}D^{\ov c}F^{\un g\ov a\ov b}-D^{\un g}D^{\ov c}F^{\un e\ov a\ov b}\}-2D^{\ov c}F^{\un d\un g}{}_{\un h}G^{\un e\ov b\un f\ov a\un h}-12D^{\un d}F^{\un f\ov b}{}_{\ov d}G^{\un e\ov c\un g\ov a\ov d}-2D^{\un e}F^{\un d\un f}{}_{\un h}G^{\ov c\ov b\un g\ov a\un h}-8D_{\ov d}F^{\ov c\un d\un e}G^{\ov d\ov b\un f\ov a\un g}-4D_{\ov d}F^{\ov c\un d\un g}\tilde G^{\ov a\ov b\un f\ov d\un e}-4D^{\ov c}D_{\ov d}F^{\un e\ov a\ov b}G^{\ov d\un f\un d\un g}\big)+F^{\un d}{}_{\ov c\ov d}\big(G_{\un e\ov e\un f}{}^{\ov a\ov d}\{8\tilde G^{\ov b\ov c\un e\ov e\un f}-12\tilde G^{\ov b\ov c\un f\ov e\un e}-8G^{\un e\ov b\ov c\ov e\un f}+8G^{\un f\ov b\ov c\ov e\un e}-4G^{\un e\ov e\un f\ov b\ov c}+4G^{\un f\ov e\un e\ov b\ov c}\}+G_{\un e\ov e\un f}{}^{\ov c\ov d}\{\tilde G^{\ov a\ov b\un e\ov e\un f}-\tilde G^{\ov a\ov b\un f\ov e\un e}-G^{\un e\ov a\ov b\ov e\un f}+G^{\un f\ov a\ov b\ov e\un e}-\tfrac{1}{2}G^{\un e\ov e\un f\ov a\ov b}+\tfrac{1}{2}G^{\un f\ov e\un e\ov a\ov b}\}+G_{\un e}{}^{\ov a\ov d}{}_{\ov e\un f}\{8\tilde G^{\ov b\ov c\un e\ov e\un f}-4G^{\un e\ov b\ov c\ov e\un f}+4G^{\un f\ov b\ov c\ov e\un e}\}+G_{\un e}{}^{\ov c\ov d}{}_{\ov e\un f}\{\tilde G^{\ov a\ov b\un e\ov e\un f}%
-\tfrac{1}{2}G^{\un e\ov a\ov b\ov e\un f}+\tfrac{1}{2}G^{\un f\ov a\ov b\ov e\un e}\}+G_{\ov e}{}^{\ov a\ov c}{}_{\ov f\un e}\{-4G^{\ov e\ov b\ov d\ov f\un e}-4G^{\ov f\ov b\ov d\ov e\un e}\}+G_{\un e}{}^{\ov a}{}_{\un f}{}^{\ov c}{}_{\ov e}\{4G^{\un e\ov b\un f\ov d\ov e}-4G^{\un f\ov b\un e\ov d\ov e}\}-2D^{\ov a}F^{\ov d}{}_{\un e\un f}D^{\ov b}F^{\ov c\un f}{}_{\un g}G^{\un e\un g}-\tfrac{1}{2}\tilde G^{\ov a\ov b}{}_{\un e\ov e\un f}\tilde G^{\ov c\ov d\un e\ov e\un f}-6\tilde G^{\ov a\ov d}{}_{\un e\ov e\un f}\tilde G^{\ov b\ov c\un e\ov e\un f}\big)+F^{\un d\ov b}{}_{\ov c}\big(G_{\un e\ov d\un f}{}^{\ov a}{}_{\ov e}\{-8\tilde G^{\ov c\ov e\un e\ov d\un f}+12\tilde G^{\ov c\ov e\un f\ov d\un e}+8G^{\un e\ov c\ov e\ov d\un f}-8G^{\un f\ov c\ov e\ov d\un e}+4G^{\un e\ov d\un f\ov c\ov e}-4G^{\un f\ov d\un e\ov c\ov e}\}+G_{\un e}{}^{\ov a}{}_{\ov d\ov e\un f}\{-8\tilde G^{\ov c\ov d\un e\ov e\un f}+4G^{\un e\ov c\ov d\ov e\un f}-4G^{\un f\ov c\ov d\ov e\un e}\}+G_{\un e}{}^{\ov c}{}_{\un f\ov d\un g}\{-2G^{\un e\ov a\un f\ov d\un g}+2G^{\un f\ov a\un e\ov d\un g}-4G^{\un f\ov d\un g\ov a\un e}\}+G_{\un e\ov d\un f}{}^{\ov c}{}_{\un g}\{-4G^{\un f\ov d\ov a\un e\un g}+4G^{\un e\ov d\un g\ov a\un f}-20G^{\un f\ov d\un g\ov a\un e}\}+G_{\un e}{}^{\ov a}{}_{\un f\ov d\ov e}\{G^{\un e\ov c\un f\ov d\ov e}-G^{\un f\ov c\un e\ov d\ov e}\}+4G_{\ov d}{}^{\ov a}{}_{\un e\ov e\un f}G^{\ov d\ov c\un e\ov e\un f}+6\tilde G^{\ov a}{}_{\ov d\un e\ov e\un f}\tilde G^{\ov c\ov d\un e\ov e\un f}+4G_{\ov d\un e\un f}G^{\un e\ov a\un f\ov c\ov d}\big)+G_{\ov c\ov d\ov e\un e}\big(D^{\ov d}F^{\un d\ov a}{}_{\ov f}\{-4G^{\ov c\ov b\ov f\ov e\un e}-4G^{\ov e\ov b\ov f\ov c\un e}\}+D^{\ov e}F^{\ov d\un d}{}_{\un f}\{-2G^{\un e\ov a\ov b\ov c\un f}-2G^{\un e\ov c\un f\ov a\ov b}\}+D^{\un d}F_{\un f}{}^{\ov a\ov e}\{4G^{\un e\ov b\un f\ov c\ov d}%
-2G^{\un f\ov b\un e\ov c\ov d}\}+D_{\un f}F^{\un d\ov b\ov e}\{4\tilde G^{\ov c\ov d\un f\ov a\un e}+2G^{\un e\ov a\un f\ov c\ov d}\}+G^{\ov c\ov d\ov b}{}_{\un f}\{-2D^{\un e}D^{\un d}F^{\un f\ov a\ov e}+D^{\un e}D^{\un f}F^{\un d\ov a\ov e}\}-D^{\ov e}F_{\un f}{}^{\ov c\ov d}G^{\un e\ov b\un d\ov a\un f}-\tfrac{1}{2}D_{\ov f}F^{\un e\ov c\ov d}G^{\ov e\ov a\ov b\ov f\un d}+4D^{\ov b}D^{\ov e}F^{\un e\ov d}{}_{\ov f}G^{\ov c\ov f\ov a\un d}-2D^{\ov b}D^{\ov e}F_{\un f}{}^{\ov c\ov d}G^{\ov a\un d\un e\un f}-2D^{\ov b}D_{\ov f}F^{\un e\ov c\ov d}G^{\ov e\ov f\ov a\un d}-4D^{\ov e}D^{\ov b}F^{\un e\ov c}{}_{\ov f}G^{\ov d\ov f\ov a\un d}-4D^{\ov e}D^{\ov c}F^{\un e\ov b}{}_{\ov f}G^{\ov a\ov f\ov d\un d}+2D^{\un e}D_{\un f}F^{\un d\ov b\ov d}G^{\ov a\ov c\ov e\un f}-D_{\un f}D^{\un d}F^{\un e\ov b\ov e}G^{\ov c\ov d\ov a\un f}+2D_{\un f}D^{\un e}F^{\un d\ov a\ov c}G^{\ov b\ov d\ov e\un f}\big)+F_{\un e\un f\un g}\big(G_{\ov c\ov d}{}^{\un f\ov a\un g}\{-16G^{\ov c\ov b\un d\ov d\un e}+12\tilde G^{\ov d\ov b\un d\ov c\un e}-16\tilde G^{\ov d\ov b\un e\ov c\un d}-12G^{\un d\ov c\un e\ov d\ov b}\}+\tilde G^{\ov b}{}_{\ov c}{}^{\un f}{}_{\ov d}{}^{\un g}\{8G^{\un d\ov d\un e\ov a\ov c}-4G^{\un e\ov d\un d\ov a\ov c}\}+G_{\un h\ov c}{}^{\ov a\un f\un d}\{-4G^{\un e\ov b\un h\ov c\un g}+4G^{\un e\ov c\un h\ov b\un g}\}+G_{\un h\ov c}{}^{\un d\ov a\un f}\{-4G^{\un e\ov b\un h\ov c\un g}+4G^{\un e\ov c\un h\ov b\un g}\}+G^{\un e}{}_{\un h}{}^{\un g}\{2G^{\un d\ov a\un h\ov b\un f}-2G^{\un h\ov a\un d\ov b\un f}\}-2G_{\ov c}{}^{\ov a\un d\ov b\un f}G^{\ov c\un e\un g}+4G_{\ov c}{}^{\ov a\un f}{}_{\ov d}{}^{\un d}\tilde G^{\ov d\ov b\un e\ov c\un g}+4G_{\ov c\ov d}{}^{\un f\ov a\un d}\tilde G^{\ov b\ov d\un e\ov c\un g}+4G^{\un e\ov b\un d}{}_{\ov c\un h}G^{\un g\ov c\un h\ov a\un f}\big)%
+G^{\ov a}{}_{\ov c\ov d\un e}\big(D^{\un d}F_{\un f}{}^{\ov b}{}_{\ov e}\{-20G^{\un f\ov e\ov c\ov d\un e}-24G^{\un e\ov d\un f\ov c\ov e}-16G^{\un f\ov d\un e\ov e\ov c}\}+D^{\ov d}F_{\ov e}{}^{\un d}{}_{\un f}\{4G^{\un e\ov c\ov b\ov e\un f}+4G^{\un e\ov e\un f\ov c\ov b}\}+D^{\un d}F_{\ov e}{}^{\un e}{}_{\un f}\{-4G^{\ov d\ov b\ov c\ov e\un f}-4G^{\ov e\ov b\ov c\ov d\un f}\}+D_{\ov e}F^{\ov d\un d}{}_{\un f}\{4G^{\un e\ov c\ov b\ov e\un f}+4G^{\un e\ov e\un f\ov c\ov b}\}-4D^{\ov d}F^{\ov b\un e}{}_{\un f}G^{\ov c\un d\un f}+8D^{\ov d}F^{\un e}{}_{\ov e\ov f}G^{\ov f\ov c\ov b\ov e\un d}-8D_{\ov e}F^{\un d\ov d}{}_{\ov f}G^{\ov e\ov b\ov c\ov f\un e}-4D^{\ov d}D^{\ov b}F^{\un e}{}_{\ov e\ov f}G^{\ov e\ov f\ov c\un d}+4D_{\un f}D_{\un g}F^{\un e\ov b\ov c}G^{\ov d\un g\un d\un f}-8D_{\ov e}D^{\ov d}F_{\un f}{}^{\ov b\ov c}G^{\ov e\un f\un d\un e}\big)+G_{\un e\un f}\big(G^{\ov a}{}_{\un g}{}^{\un e}{}_{\un h}\{D^{\un g}D^{\un d}F^{\ov b\un f\un h}-2D^{\un h}D^{\un d}F^{\ov b\un f\un g}-D^{\un h}D^{\un g}F^{\ov b\un d\un f}\}+F^{\un d\ov a}{}_{\ov c}\{D^{\ov b}F_{\ov d}{}^{\un e}{}_{\un g}D^{\ov c}F^{\ov d\un f\un g}+D_{\ov d}F^{\ov b\un e}{}_{\un g}D^{\ov d}F^{\ov c\un f\un g}\}+D_{\un g}F^{\un d\ov a}{}_{\ov c}\{-4G^{\un e\ov c\un g\ov b\un f}+4G^{\un g\ov c\un e\ov b\un f}\}+D^{\un e}D_{\ov c}F_{\un g}{}^{\ov a\ov b}\{\tfrac{1}{2}G^{\ov c\un f\un d\un g}-\tfrac{1}{2}G^{\ov c\un g\un d\un f}\}+D_{\un g}D_{\ov c}F^{\un f\ov a\ov b}\{-G^{\ov c\un e\un d\un g}+G^{\ov c\un g\un d\un e}\}+G_{\un g}{}^{\ov b\un f\ov a}{}_{\un h}\{-\tfrac{1}{2}D^{\un e}F^{\un d\un g\un h}+D^{\un g}F^{\un d\un e\un h}\}+6D^{\un d}F_{\un g}{}^{\ov b}{}_{\ov c}G^{\un g\ov c\un e\ov a\un f}+\tfrac{3}{2}D_{\un g}F^{\un d\un f}{}_{\un h}G^{\un e\ov b\un g\ov a\un h}\big)+G^{\ov a\ov b}{}_{\ov c\un e}\big(D_{\un f}F^{\un d}{}_{\ov d\ov e}\{2G^{\ov c\ov e\un e\ov d\un f}%
+\tilde G^{\ov d\ov e\un f\ov c\un e}+G^{\un e\ov d\ov e\ov c\un f}-G^{\un f\ov d\ov e\ov c\un e}+G^{\un e\ov c\un f\ov d\ov e}-G^{\un f\ov c\un e\ov d\ov e}\}+D_{\ov d}F_{\ov e}{}^{\un d}{}_{\un f}\{-2G^{\ov d\ov e\un f\ov c\un e}-2\tilde G^{\ov c\ov e\un e\ov d\un f}+2G^{\un e\ov c\ov e\ov d\un f}+2G^{\un e\ov d\un f\ov c\ov e}-4G^{\un f\ov d\un e\ov c\ov e}\}+D^{\ov c}F_{\un f\ov d\ov e}\{2G^{\un d\ov e\un e\ov d\un f}-2G^{\un e\ov e\un f\ov d\un d}\}\big)+D_{\ov c}F_{\un e\ov d\ov e}\big(G^{\ov c\ov a\ov b\ov e}{}_{\un f}\{-2G^{\ov d\un e\un d\un f}+4G^{\ov d\un f\un d\un e}\}+G^{\ov a}{}_{\ov f}{}^{\ov e\un d}\{-4G^{\ov c\ov b\ov f\ov d\un e}-4G^{\ov d\ov b\ov f\ov c\un e}\}-8G^{\ov c\ov a}{}_{\ov f}{}^{\ov e\un d}G^{\ov b\ov f\ov d\un e}+4G_{\ov f}{}^{\ov a\ov b\ov c\un e}G^{\ov d\ov f\ov e\un d}-4G_{\ov f}{}^{\ov a\ov b\ov e\un e}G^{\ov c\ov f\ov d\un d}+6G_{\ov f}{}^{\ov d\ov e\ov a\un d}G^{\ov c\ov f\ov b\un e}\big)+G_{\ov c\un e\un f}\big(G^{\ov a\un d\un e}{}_{\un g}\{2D^{\ov b}F^{\ov c\un f\un g}+2D^{\ov c}F^{\ov b\un f\un g}\}-2D^{\ov b}F_{\ov d}{}^{\un e\un f}G^{\ov c\ov d\ov a\un d}-4D_{\un g}F^{\un d\ov b\ov c}G^{\ov a\un e\un f\un g}+2D_{\ov d}F^{\ov a\un d\un f}G^{\ov c\ov d\ov b\un e}\big)+D_{\un e}F_{\un f\un g\un h}\big(G_{\ov c}{}^{\un g\un d\un h}\{2G^{\un e\ov c\un f\ov a\ov b}-2G^{\un f\ov c\un e\ov a\ov b}\}+G^{\un d\un h}\{2G^{\un e\ov b\un f\ov a\un g}-2G^{\un f\ov b\un e\ov a\un g}\}\big)+G^{\ov a}{}_{\un e\un f\un g}\big(-8D^{\ov b}F^{\un d}{}_{\ov c\ov d}G^{\un e\ov d\un f\ov c\un g}-2D^{\un d}F^{\ov b\un g}{}_{\un h}G^{\un e\un h\un f}+4D^{\un d}F^{\un f}{}_{\ov c\ov d}G^{\un g\ov b\un e\ov c\ov d}-2D^{\un e}F^{\ov b\un g}{}_{\un h}G^{\un d\un h\un f}\big)+F^{\ov b\un d}{}_{\un e}G_{\un f}{}^{\ov a}{}_{\un g\ov c\ov d}\{4G^{\un f\ov c\un g\ov d\un e}%
-4G^{\un g\ov c\un f\ov d\un e}\}+F^{\un d\ov a}{}_{\ov c}G_{\ov d}{}^{\ov b}{}_{\ov e\ov f\un e}\{4G^{\ov d\ov c\ov e\ov f\un e}+4G^{\ov f\ov c\ov e\ov d\un e}\}+D_{\un e}F_{\ov c\un f\un g}G_{\ov d}{}^{\un e\un d\un f}\{-2G^{\ov c\ov a\ov b\ov d\un g}-2G^{\ov d\ov a\ov b\ov c\un g}\}+\tilde G_{\ov c\un e\un f\un g}\big(-8D^{\un d}F^{\un e\ov a}{}_{\ov d}\tilde G^{\ov b\ov d\un f\ov c\un g}-12D^{\un d}F^{\un e\ov b}{}_{\ov d}G^{\ov c\ov d\un f\ov a\un g}\big)-2F^{\ov a\un d}{}_{\un e}G^{\ov b}{}_{\ov c\ov d\ov e\un f}\tilde G^{\ov c\ov d\un e\ov e\un f}+8D_{\ov c}F_{\ov d}{}^{\un d}{}_{\un e}G^{\ov b}{}_{\ov e}{}^{\ov d}{}_{\un f}G^{\un e\ov c\un f\ov e\ov a}\big]$\allowbreak\ 
$+G_{\ov a\ov b\ov c\un d}\big[F_{\ov d\un e\un f}\big(D^{\un f}F^{\ov d\un d}{}_{\un g}\{-12G^{\ov c\ov b\un g\ov a\un e}-2G^{\un g\ov a\ov b\ov c\un e}-2G^{\un g\ov c\un e\ov a\ov b}\}+D^{\ov d}F^{\un f\ov b}{}_{\ov e}\{4G^{\ov c\ov a\un d\ov e\un e}-8\tilde G^{\ov a\ov e\un e\ov c\un d}\}+D^{\ov d}F^{\un f\ov c}{}_{\ov e}\{-2G^{\un d\ov a\ov b\ov e\un e}-2G^{\un d\ov e\un e\ov a\ov b}\}+D_{\un g}F^{\ov d\un d\un f}\{2G^{\un g\ov a\ov b\ov c\un e}+2G^{\un g\ov c\un e\ov a\ov b}\}+G^{\ov a\ov b}{}_{\ov e}{}^{\un e}\{2D^{\un d}D^{\ov d}F^{\un f\ov c\ov e}-2D^{\un f}D^{\ov d}F^{\un d\ov c\ov e}\}+G^{\un d\ov b}{}_{\un g}{}^{\ov a\un e}\{4D^{\ov d}F^{\ov c\un f\un g}+4D^{\un g}F^{\un f\ov c\ov d}\}-4D^{\ov d}F^{\ov c\un d}{}_{\un g}G^{\un f\ov b\un g\ov a\un e}-\tfrac{1}{2}D^{\ov d}F^{\un f\ov a\ov b}G^{\ov c\un d\un e}+8D^{\un d}F^{\ov d\un f}{}_{\un g}G^{\ov c\ov b\un g\ov a\un e}+8D^{\un f}F_{\un g}{}^{\ov c\ov d}G^{\un d\ov a\un g\ov b\un e}-2D_{\ov e}F^{\un d\ov a\ov b}G^{\ov d\ov c\un f\ov e\un e}-8D^{\un d}D^{\ov c}F^{\un e\ov a}{}_{\ov e}G^{\ov b\ov e\ov d\un f}-4D^{\un d}D^{\ov d}F^{\un f\ov a}{}_{\ov e}G^{\ov b\ov e\ov c\un e}-2D_{\un g}D^{\ov c}F^{\un e\ov a\ov b}G^{\ov d\un f\un d\un g}\big)+F_{\ov d}{}^{\un d}{}_{\un e}\big(D^{\ov d}F_{\un f}{}^{\ov c}{}_{\ov e}\{-2G^{\un e\ov a\ov b\ov e\un f}-2G^{\un e\ov e\un f\ov a\ov b}\}+D_{\un f}F^{\un e\ov d}{}_{\ov e}\{-2G^{\ov c\ov a\ov b\ov e\un f}-2G^{\ov e\ov a\ov b\ov c\un f}\}+D_{\un f}F_{\un g}{}^{\ov c\ov d}\{-4G^{\un f\ov a\un g\ov b\un e}+4G^{\un g\ov a\un f\ov b\un e}\}+D_{\ov e}F_{\un f}{}^{\ov c\ov d}\{4G^{\ov e\ov a\un f\ov b\un e}-2\tilde G^{\ov a\ov b\un e\ov e\un f}\}-D^{\ov d}F_{\un f}{}^{\ov a\ov b}G^{\ov c\un f\un e}+2D^{\un e}F_{\un f}{}^{\ov c}{}_{\ov e}G^{\ov d\ov a\ov b\ov e\un f}+2D^{\un e}F_{\un f}{}^{\ov d}{}_{\ov e}G^{\ov c\ov a\ov b\ov e\un f}%
-4D_{\un f}F^{\ov c\un e}{}_{\un g}G^{\ov d\ov b\un g\ov a\un f}-4D_{\un f}F^{\ov d\un e}{}_{\un g}G^{\ov c\ov b\un g\ov a\un f}-2D_{\ov e}F_{\un f}{}^{\ov a\ov b}G^{\un e\ov d\ov e\ov c\un f}-4D_{\un f}D^{\ov c}F^{\un e\ov a}{}_{\ov e}G^{\ov b\ov e\ov d\un f}+2D_{\un f}D^{\ov c}F_{\un g}{}^{\ov a\ov b}G^{\ov d\un f\un e\un g}+2D_{\un f}D^{\ov d}F_{\un g}{}^{\ov a\ov b}G^{\ov c\un f\un e\un g}\big)+F^{\ov c}{}_{\un e\un f}\big(G^{\un e}{}_{\un g}\{-\tfrac{1}{2}D^{\un d}D^{\un f}F^{\un g\ov a\ov b}+D^{\un d}D^{\un g}F^{\un f\ov a\ov b}+\tfrac{1}{2}D^{\un f}D^{\un d}F^{\un g\ov a\ov b}-D^{\un f}D^{\un g}F^{\un d\ov a\ov b}\}+D^{\un f}F_{\ov d}{}^{\un d}{}_{\un g}\{4G^{\ov d\ov a\un g\ov b\un e}-2\tilde G^{\ov a\ov b\un e\ov d\un g}\}+D_{\un g}F^{\un d\un f}{}_{\un h}\{-2G^{\un g\ov b\un h\ov a\un e}+2G^{\un h\ov b\un g\ov a\un e}\}+D_{\un g}F_{\ov d}{}^{\un d\un f}\{-4G^{\ov d\ov a\un g\ov b\un e}+2\tilde G^{\ov a\ov b\un e\ov d\un g}\}+D_{\un g}D_{\ov d}F^{\un e\ov a\ov b}\{-2G^{\ov d\un f\un d\un g}+2G^{\ov d\un g\un d\un f}\}\big)+G_{\un e\ov d\un f}{}^{\ov a\ov b}\big(4G^{\un e\ov d\ov c\un f\un d}-2G^{\un f\ov d\ov c\un e\un d}-2G^{\un d\ov c\un e\ov d\un f}+4G^{\un d\ov c\un f\ov d\un e}-4G^{\un d\ov d\un e\ov c\un f}+4G^{\un e\ov c\un f\ov d\un d}+4G^{\un e\ov d\un d\ov c\un f}-2G^{\un e\ov d\un f\ov c\un d}-2G^{\un f\ov c\un d\ov d\un e}-4G^{\un f\ov c\un e\ov d\un d}-4G^{\un f\ov d\un d\ov c\un e}+2G^{\un f\ov d\un e\ov c\un d}\big)+G_{\un e}{}^{\ov a\ov b}{}_{\ov d\un f}\big(4G^{\un e\ov d\ov c\un f\un d}-2G^{\un f\ov d\ov c\un e\un d}-2G^{\un d\ov c\un e\ov d\un f}+4G^{\un d\ov c\un f\ov d\un e}-4G^{\un d\ov d\un e\ov c\un f}+4G^{\un e\ov c\un f\ov d\un d}+4G^{\un e\ov d\un d\ov c\un f}-2G^{\un e\ov d\un f\ov c\un d}-4G^{\un f\ov c\un e\ov d\un d}-4G^{\un f\ov d\un d\ov c\un e}%
+2G^{\un f\ov d\un e\ov c\un d}\big)+G_{\ov d}{}^{\ov a\ov b}{}_{\ov e\un e}\big(2G^{\ov d\ov c\un d\ov e\un e}+2G^{\ov d\ov e\un e\ov c\un d}+2G^{\ov e\ov d\un e\ov c\un d}+2\tilde G^{\ov c\ov d\un d\ov e\un e}-2G^{\un d\ov c\ov d\ov e\un e}-2G^{\un d\ov c\ov e\ov d\un e}-2G^{\un d\ov d\un e\ov c\ov e}-2G^{\un d\ov e\un e\ov c\ov d}+4G^{\un e\ov d\un d\ov c\ov e}+4G^{\un e\ov e\un d\ov c\ov d}\big)+G^{\ov a\ov b}{}_{\ov d\un e}\big(D^{\un e}F_{\un f}{}^{\ov d}{}_{\ov e}\{-3D^{\un d}F^{\un f\ov c\ov e}+6D^{\un f}F^{\un d\ov c\ov e}\}+D_{\un f}F^{\un d\un e}{}_{\un g}\{D^{\un f}F^{\un g\ov c\ov d}-D^{\un g}F^{\un f\ov c\ov d}\}+D_{\ov e}F_{\un f}{}^{\ov c\ov d}\{2D^{\un e}F^{\ov e\un d\un f}-2D^{\un f}F^{\ov e\un d\un e}\}+\tfrac{1}{2}D^{\ov c}F^{\un d}{}_{\ov e\ov f}D^{\ov d}F^{\un e\ov e\ov f}+D^{\un d}F_{\un f}{}^{\ov d}{}_{\ov e}D^{\un e}F^{\un f\ov c\ov e}-2D_{\un f}F^{\un d\ov c}{}_{\ov e}D^{\un f}F^{\un e\ov d\ov e}+D_{\ov e}F^{\un d\ov c}{}_{\ov f}D^{\ov e}F^{\un e\ov d\ov f}\big)+\tilde G^{\ov a\ov b}{}_{\un e\ov d\un f}\big(-4G^{\un d\ov c\ov d\un e\un f}+4G^{\un f\ov d\ov c\un e\un d}+4G^{\un d\ov c\un e\ov d\un f}-8G^{\un d\ov c\un f\ov d\un e}-4G^{\un d\ov d\un f\ov c\un e}-2G^{\un e\ov c\un d\ov d\un f}+2G^{\un e\ov d\un f\ov c\un d}+4G^{\un f\ov c\un d\ov d\un e}+8G^{\un f\ov d\un d\ov c\un e}-4G^{\un f\ov d\un e\ov c\un d}\big)+F^{\ov b}{}_{\un e\un f}\big(G^{\ov a}{}_{\un g}{}^{\un e}\{-4D^{\un d}F^{\ov c\un f\un g}+2D^{\un f}F^{\ov c\un d\un g}\}+G^{\ov c}{}_{\un g}{}^{\un e}\{-2D^{\un d}F^{\ov a\un f\un g}+2D^{\un f}F^{\ov a\un d\un g}\}+G^{\un e}{}_{\un g}\{-2D^{\un d}D^{\ov c}F^{\ov a\un f\un g}+2D^{\un f}D^{\ov c}F^{\ov a\un d\un g}\}+2D^{\ov c}F^{\ov a\un d}{}_{\un g}G^{\un f\un g\un e}-2D^{\ov c}F^{\ov a\un f}{}_{\un g}G^{\un d\un g\un e}\big)+F^{\ov c\un d}{}_{\un e}\big(D_{\ov d}F_{\un f}{}^{\ov b}{}_{\ov e}\{4G^{\ov d\ov a\un f\ov e\un e}%
-4G^{\un f\ov a\ov e\ov d\un e}-4G^{\un f\ov d\un e\ov a\ov e}\}+D^{\ov b}F_{\un f\ov d\ov e}\{-2G^{\un f\ov d\ov e\ov a\un e}-2G^{\un f\ov a\un e\ov d\ov e}\}+D_{\un f}F_{\un g}{}^{\ov b}{}_{\ov d}\{2G^{\un f\ov d\un g\ov a\un e}-2G^{\un g\ov d\un f\ov a\un e}\}-2D_{\un f}D^{\ov a}F^{\un e}{}_{\ov d\ov e}G^{\ov d\ov e\ov b\un f}\big)+G_{\un e\un f}{}^{\un d}\big(2G^{\ov c\ov b\un e\ov a\un f}-4G^{\ov c\ov b\un f\ov a\un e}-G^{\un e\ov a\ov b\ov c\un f}+G^{\un f\ov a\ov b\ov c\un e}-G^{\un e\ov c\un f\ov a\ov b}+G^{\un f\ov c\un e\ov a\ov b}\big)+D_{\un e}F_{\ov d}{}^{\un d}{}_{\un f}\big(D^{\ov c}F_{\un g}{}^{\ov a\ov b}\{-2G^{\ov d\un e\un f\un g}+2G^{\ov d\un f\un e\un g}\}+G^{\ov a\ov b\ov c}{}_{\un g}\{-D^{\un e}F^{\ov d\un f\un g}+D^{\un f}F^{\ov d\un e\un g}\}-4D^{\ov c}F^{\un e\ov b}{}_{\ov e}G^{\ov a\ov e\ov d\un f}\big)+D^{\ov b}F_{\un e\ov d\ov e}\big(-4D^{\ov a}F^{\un e\ov e}{}_{\ov f}G^{\ov d\ov f\ov c\un d}+2D^{\ov a}F_{\un f}{}^{\ov d\ov e}G^{\ov c\un d\un e\un f}-2D^{\un e}F^{\ov c\un d}{}_{\un f}G^{\ov d\ov e\ov a\un f}+D_{\ov f}F^{\un e\ov d\ov e}G^{\ov a\ov f\ov c\un d}\big)+D_{\un e}F_{\un f}{}^{\ov c}{}_{\ov d}\big(G^{\ov a\ov b}{}_{\ov e}{}^{\un d}\{D^{\un e}F^{\un f\ov d\ov e}-D^{\un f}F^{\un e\ov d\ov e}\}+\tfrac{1}{2}D^{\ov d}F^{\un f\ov a\ov b}G^{\un d\un e}+2D^{\un f}F_{\un g}{}^{\ov a\ov b}G^{\ov d\un e\un d\un g}\big)+G_{\un e}{}^{\un d}{}_{\un f}\big(-2G^{\ov c\ov b\un e\ov a\un f}+\tfrac{1}{2}G^{\un f\ov a\ov b\ov c\un e}-4G^{\un e\ov a\un f\ov b\ov c}+\tfrac{1}{2}G^{\un f\ov c\un e\ov a\ov b}\big)+D_{\ov d}F_{\un e}{}^{\ov a\ov b}\big(2F^{\un e}{}_{\un f\un g}G^{\un f\ov c\un d\ov d\un g}+D^{\un d}F_{\un f}{}^{\ov c\ov d}G^{\un e\un f}-4D_{\ov e}F_{\un f}{}^{\ov c\ov d}G^{\ov e\un d\un e\un f}\big)+G^{\un d}{}_{\un e\un f}\big(\tfrac{3}{2}G^{\un e\ov a\ov b\ov c\un f}%
-G^{\un f\ov a\ov b\ov c\un e}+\tfrac{1}{2}G^{\un e\ov c\un f\ov a\ov b}\big)+D^{\ov b}F_{\un e}{}^{\ov c}{}_{\ov d}\big(4D^{\ov a}F^{\ov d\un e}{}_{\un f}G^{\un d\un f}+2D^{\ov a}F^{\un d}{}_{\ov e\ov f}G^{\ov e\ov f\ov d\un e}\big)+D^{\un d}F_{\un e\ov d\ov e}\big(\tfrac{1}{2}D^{\un e}F_{\un f}{}^{\ov d\ov e}G^{\ov a\ov b\ov c\un f}+2D_{\un f}F^{\un e\ov a\ov d}G^{\ov b\ov e\ov c\un f}\big)+D_{\ov d}F_{\un e\ov e\ov f}\big(\tfrac{1}{2}D^{\ov c}F^{\un e\ov e\ov f}G^{\ov a\ov b\ov d\un d}-D^{\ov d}F^{\un e\ov c\ov e}G^{\ov a\ov b\ov f\un d}\big)+G^{\ov c\ov b}{}_{\ov d\ov e\un e}\big(8G^{\un d\ov a\ov d\ov e\un e}+8G^{\un d\ov e\un e\ov a\ov d}\big)+G^{\ov c}{}_{\ov d\ov e}{}^{\ov b}{}_{\un e}\big(2G^{\un d\ov d\ov e\ov a\un e}+2G^{\un d\ov a\un e\ov d\ov e}\big)+G_{\ov d}{}^{\ov b}{}_{\ov e}{}^{\ov c}{}_{\un e}\big(4G^{\un d\ov a\ov e\ov d\un e}+4G^{\un d\ov d\un e\ov a\ov e}\big)+G_{\ov d\ov e}{}^{\ov b}{}_{\un e}\big(-2F^{\ov a\un d}{}_{\un f}D^{\un e}D^{\ov c}F^{\un f\ov d\ov e}+2F^{\ov a\un e}{}_{\un f}D^{\un d}D^{\ov c}F^{\un f\ov d\ov e}\big)+G_{\ov d}{}^{\ov a}{}_{\un e}{}^{\ov b}{}_{\un f}\big(8F^{\un e\un f}{}_{\un g}D^{\un g}F^{\un d\ov c\ov d}-12G^{\un d\ov c\ov d\un e\un f}\big)+G_{\ov d}{}^{\ov b}{}_{\un e}{}^{\ov a}{}_{\un f}\big(-8G^{\un d\ov d\un e\ov c\un f}+8G^{\un e\ov c\un d\ov d\un f}\big)+G_{\un e\ov d}{}^{\un d\ov a}{}_{\ov e}\big(8G^{\ov c\ov e\ov b\ov d\un e}+8G^{\ov d\ov e\ov b\ov c\un e}\big)-6D^{\un d}F_{\un e}{}^{\ov a}{}_{\ov d}D_{\un f}F^{\un e\ov d}{}_{\ov e}G^{\ov b\ov e\ov c\un f}-2D_{\un e}F_{\un f}{}^{\ov a}{}_{\ov d}D_{\un g}F^{\un f\ov b\ov d}G^{\ov c\un e\un d\un g}+4D_{\ov d}F^{\ov a}{}_{\un e\un f}D^{\ov d}F^{\un f\ov b\ov c}G^{\un d\un e}-8G^{\ov a}{}_{\ov d\ov e}{}^{\ov b}{}_{\un e}G^{\ov c\ov d\un d\ov e\un e}-2G^{\ov b}{}_{\ov d\ov e}{}^{\ov a}{}_{\un e}\tilde G^{\ov d\ov e\un e\ov c\un d}%
+G_{\ov d}{}^{\ov a\ov b\ov c}{}_{\un e}G^{\ov d\un d\un e}+12G^{\ov c\ov a}{}_{\un e\ov d\un f}G^{\un d\ov b\un e\ov d\un f}+16G^{\ov c\ov b}{}_{\un e\ov d\un f}G^{\un d\ov a\ov d\un e\un f}+2G^{\ov c}{}_{\un e\un f}G^{\un f\ov b\un e\ov a\un d}+16G_{\un e}{}^{\ov c}{}_{\un f\ov d}{}^{\ov b}G^{\un d\ov a\un f\ov d\un e}\big]$\allowbreak\ 
$+G_{\ov a\un d\un e\un f}\big[F_{\ov b}{}^{\un f}{}_{\un g}\big(D^{\ov a}F^{\un d}{}_{\ov c\ov d}\{-12G^{\ov b\ov c\un e\ov d\un g}-4G^{\ov b\ov c\un g\ov d\un e}\}+D^{\ov b}F^{\ov a\un g}{}_{\un h}\{-2G^{\un d\un e\un h}+2G^{\un d\un h\un e}\}+D^{\ov b}F^{\un e}{}_{\ov c\ov d}\{-4\tilde G^{\ov c\ov d\un g\ov a\un d}-2G^{\un d\ov a\un g\ov c\ov d}\}+D^{\un d}F^{\un e}{}_{\ov c\ov d}\{-2G^{\ov a\ov c\ov d\ov b\un g}-2G^{\ov b\ov c\ov d\ov a\un g}\}+G^{\ov b}{}_{\un h}{}^{\un e}\{2D^{\un d}F^{\ov a\un g\un h}-2D^{\un g}F^{\ov a\un d\un h}\}+G_{\ov c}{}^{\un e\un g}\{4D^{\ov a}F^{\un d\ov b\ov c}-2D^{\ov c}F^{\un d\ov a\ov b}\}+G^{\un e}{}_{\un h}\{2D^{\un d}D^{\ov b}F^{\ov a\un g\un h}-2D^{\un g}D^{\ov b}F^{\ov a\un d\un h}\}-2D^{\ov b}F^{\ov a\un d}{}_{\un h}G^{\un g\un h\un e}-4D^{\ov b}F^{\un g\ov a}{}_{\ov c}G^{\ov c\un d\un e}+2D^{\un d}F^{\ov b\un g}{}_{\un h}G^{\ov a\un h\un e}\big)+D_{\un g}F^{\un e}{}_{\ov b\ov c}\big(D^{\un f}F_{\un h}{}^{\ov b\ov c}\{-G^{\ov a\un d\un g\un h}+4G^{\ov a\un g\un d\un h}+2\tilde G^{\ov a\un h\un d\un g}\}+D^{\un g}F_{\un h}{}^{\ov b\ov c}\{G^{\ov a\un d\un f\un h}-2G^{\ov a\un f\un d\un h}-2\tilde G^{\ov a\un h\un d\un f}\}+F^{\un d\un f}{}_{\un h}\{4G^{\un g\ov a\un h\ov b\ov c}-2G^{\un h\ov a\un g\ov b\ov c}\}+F^{\un d\un g}{}_{\un h}\{2\tilde G^{\ov b\ov c\un f\ov a\un h}-2G^{\un f\ov a\un h\ov b\ov c}\}+12F^{\ov a\un f}{}_{\un h}G^{\un d\ov b\un g\ov c\un h}-\tfrac{1}{2}D^{\ov a}F^{\un f\ov b\ov c}G^{\un d\un g}\big)+G_{\ov b\un g}{}^{\un e}\big(2F^{\un f\un g}{}_{\un h}D^{\un h}F^{\un d\ov a\ov b}-4G^{\un d\ov a\ov b\un f\un g}+4G^{\un g\ov b\ov a\un f\un d}+4G^{\un d\ov a\un f\ov b\un g}-8G^{\un d\ov a\un g\ov b\un f}-4G^{\un d\ov b\un g\ov a\un f}-2G^{\un f\ov a\un d\ov b\un g}+2G^{\un f\ov b\un g\ov a\un d}+4G^{\un g\ov a\un d\ov b\un f}%
+8G^{\un g\ov b\un d\ov a\un f}-4G^{\un g\ov b\un f\ov a\un d}\big)+F_{\ov b}{}^{\un e}{}_{\un g}\big(G^{\ov a}{}_{\un h}{}^{\un g}\{-2D^{\un d}F^{\ov b\un f\un h}+2D^{\un f}F^{\ov b\un d\un h}\}+G^{\ov b}{}_{\un h}{}^{\un g}\{-2D^{\un d}F^{\ov a\un f\un h}+2D^{\un f}F^{\ov a\un d\un h}\}+G^{\un g}{}_{\un h}\{-2D^{\un d}D^{\ov a}F^{\ov b\un f\un h}+2D^{\un f}D^{\ov a}F^{\ov b\un d\un h}\}+2D^{\ov a}F^{\ov b\un d}{}_{\un h}G^{\un f\un h\un g}-2D^{\ov a}F^{\ov b\un f}{}_{\un h}G^{\un d\un h\un g}+4D^{\ov a}F^{\un f\ov b}{}_{\ov c}G^{\ov c\un d\un g}+8D^{\ov b}F^{\un d}{}_{\ov c\ov d}G^{\ov a\ov c\un f\ov d\un g}\big)+G^{\un d}{}_{\ov b}{}^{\un e}{}_{\ov c\un g}\big(2F^{\ov a\un f}{}_{\un h}D^{\un h}F^{\un g\ov b\ov c}+8F^{\ov a\un g}{}_{\un h}D^{\un h}F^{\un f\ov b\ov c}-12G^{\ov a\ov b\un f\ov c\un g}+12G^{\ov a\ov c\un f\ov b\un g}+16\tilde G^{\ov c\ov b\un f\ov a\un g}-8\tilde G^{\ov c\ov b\un g\ov a\un f}-8G^{\un f\ov b\ov c\ov a\un g}+12G^{\un g\ov c\ov b\ov a\un f}+4G^{\un f\ov a\un g\ov b\ov c}+8G^{\un g\ov a\un f\ov c\ov b}\big)+G^{\un e}{}_{\un g}\big(F_{\ov b}{}^{\un g}{}_{\un h}\{D^{\un d}D^{\un f}F^{\un h\ov a\ov b}-2D^{\un d}D^{\un h}F^{\un f\ov a\ov b}+D^{\un f}D^{\un h}F^{\un d\ov a\ov b}\}+D^{\ov a}F^{\un f}{}_{\ov b\ov c}\{-D^{\un d}F^{\un g\ov b\ov c}+2D^{\un g}F^{\un d\ov b\ov c}\}-D^{\ov a}F^{\un d}{}_{\ov b\ov c}D^{\un g}F^{\un f\ov b\ov c}+2D^{\un d}F_{\ov b}{}^{\un f}{}_{\un h}D^{\ov b}F^{\ov a\un g\un h}-2D_{\ov b}F^{\un d\ov a}{}_{\ov c}D^{\ov b}F^{\ov c\un f\un g}+4D_{\ov b}F^{\un f\ov a}{}_{\ov c}D^{\ov b}F^{\ov c\un d\un g}\big)+G^{\un f}{}_{\ov b\un g\ov c}{}^{\un e}\big(-2F^{\ov a\un d}{}_{\un h}D^{\un h}F^{\un g\ov b\ov c}-18G^{\ov a\ov c\un d\ov b\un g}-16\tilde G^{\ov c\ov b\un d\ov a\un g}+14\tilde G^{\ov c\ov b\un g\ov a\un d}+16G^{\un g\ov b\ov c\ov a\un d}%
-8G^{\un d\ov a\un g\ov b\ov c}+12G^{\un g\ov a\un d\ov b\ov c}\big)+G^{\ov a}{}_{\ov b\un g\ov c}{}^{\un e}\big(4G^{\un d\ov b\ov c\un f\un g}-12G^{\un f\ov b\ov c\un d\un g}-8G^{\un g\ov b\ov c\un d\un f}+12G^{\un d\ov c\un f\ov b\un g}-10G^{\un f\ov c\un d\ov b\un g}+20G^{\un f\ov c\un g\ov b\un d}\big)+G_{\un g\ov b}{}^{\un e}{}_{\ov c}{}^{\un d}\big(24G^{\ov a\ov b\un g\ov c\un f}+24G^{\ov a\ov c\un f\ov b\un g}-4G^{\un f\ov c\ov b\ov a\un g}+4G^{\un g\ov c\ov b\ov a\un f}-8G^{\un f\ov a\un g\ov c\ov b}+8G^{\un g\ov a\un f\ov c\ov b}\big)+F^{\ov a\un d}{}_{\un g}\big(D_{\ov b}F^{\un e}{}_{\ov c\ov d}\{2G^{\un f\ov c\ov d\ov b\un g}+2G^{\un f\ov b\un g\ov c\ov d}\}+G_{\un h\ov b}{}^{\un e}{}_{\ov c}{}^{\un g}\{4D^{\un f}F^{\un h\ov b\ov c}-4D^{\un h}F^{\un f\ov b\ov c}\}-8D_{\ov b}F^{\un f}{}_{\ov c\ov d}G^{\ov b\ov d\un e\ov c\un g}\big)+D^{\ov a}F_{\un g\ov b\ov c}\big(-4F^{\un d\un f}{}_{\un h}G^{\un h\ov b\un g\ov c\un e}-D^{\un d}F^{\un e\ov b\ov c}G^{\un f\un g}+4D_{\ov d}F^{\un d\ov b\ov c}G^{\ov d\un e\un f\un g}-4D_{\ov d}F^{\un e\ov b\ov c}G^{\ov d\un d\un f\un g}-4D_{\ov d}F^{\un f\ov b\ov c}G^{\ov d\un e\un d\un g}\big)+G_{\ov b\ov c\ov d}{}^{\ov a\un f}\big(-8G^{\ov b\ov d\un e\ov c\un d}-4\tilde G^{\ov c\ov d\un d\ov b\un e}+4\tilde G^{\ov c\ov d\un e\ov b\un d}+2G^{\un d\ov c\ov d\ov b\un e}+2G^{\un d\ov b\un e\ov c\ov d}\big)+G_{\un g\ov b}{}^{\un f}{}_{\ov c}{}^{\un e}\big(24G^{\ov a\ov c\un d\ov b\un g}+12\tilde G^{\ov b\ov c\un g\ov a\un d}-8G^{\un g\ov b\ov c\ov a\un d}+8G^{\un d\ov a\un g\ov b\ov c}-8G^{\un g\ov a\un d\ov b\ov c}\big)+G^{\ov a}{}_{\ov b\ov c\ov d}{}^{\un f}\big(8G^{\ov d\ov c\un d\ov b\un e}-16G^{\ov d\ov c\un e\ov b\un d}+2G^{\un d\ov b\ov c\ov d\un e}+2G^{\un d\ov d\un e\ov b\ov c}\big)+G^{\ov a}{}_{\ov b}{}^{\un f}{}_{\ov c\un g}\big(-8F_{\ov d}{}^{\un d\un g}D^{\ov d}F^{\un e\ov b\ov c}%
+12G^{\un d\ov c\un g\ov b\un e}-4G^{\un e\ov c\un g\ov b\un d}-24G^{\un g\ov c\un d\ov b\un e}\big)+F^{\ov a}{}_{\un g\un h}\big(G_{\un i}{}^{\un e\un g}\{-2D^{\un f}F^{\un d\un h\un i}-2D^{\un i}F^{\un d\un f\un h}\}+8D^{\un f}F^{\un d}{}_{\ov b\ov c}G^{\un h\ov b\un e\ov c\un g}\big)+G^{\ov a\un f}{}_{\un g}\big(-G^{\un d\un e\un g}+G^{\un d\un g\un e}-2G^{\un g\un d\un e}\big)+G^{\un d}{}_{\ov b\un g\ov c}{}^{\un e}\big(-12\tilde G^{\ov c\ov b\un g\ov a\un f}+8G^{\un f\ov a\un g\ov b\ov c}-8G^{\un g\ov a\un f\ov b\ov c}\big)+G_{\un g\ov b}{}^{\un d}{}_{\ov c}{}^{\un e}\big(-24G^{\ov a\ov b\un g\ov c\un f}-8G^{\un f\ov a\un g\ov b\ov c}+8G^{\un g\ov a\un f\ov b\ov c}\big)+F^{\ov a\un f}{}_{\un g}\big(8D_{\un h}F^{\un d}{}_{\ov b\ov c}G^{\un h\ov b\un e\ov c\un g}+16D_{\ov b}F^{\un d}{}_{\ov c\ov d}G^{\ov b\ov d\un e\ov c\un g}\big)+F_{\ov b\un g\un h}\big(-2D^{\un f}F^{\un d\ov a\ov b}G^{\un h\un e\un g}-2D^{\un f}F^{\un h\ov a\ov b}G^{\un d\un e\un g}\big)+G_{\ov b\ov c}{}^{\un e}{}_{\ov d}{}^{\un f}\big(8G^{\ov a\ov d\ov c\ov b\un d}+16G^{\ov b\ov d\ov c\ov a\un d}\big)+G^{\ov a\un d}{}_{\un g}\big(-G^{\un f\un g\un e}+G^{\un g\un f\un e}\big)+4F_{\ov b}{}^{\un d}{}_{\un g}D_{\ov c}F^{\un f\ov a\ov b}G^{\ov c\un e\un g}+3D^{\un d}F^{\un e}{}_{\ov b\ov c}D_{\un g}F_{\un h}{}^{\ov b\ov c}G^{\ov a\un g\un f\un h}-2D_{\ov b}F^{\un e}{}_{\ov c\ov d}D^{\ov b}F_{\un g}{}^{\ov c\ov d}G^{\ov a\un d\un f\un g}-24G^{\ov a}{}_{\ov b\un g\ov c}{}^{\un d}G^{\un g\ov b\un e\ov c\un f}\big]$\allowbreak\ 
$+G_{\un d\un e}\big[F_{\ov a}{}^{\un e}{}_{\un f}\big(D^{\un d}F_{\un g\ov b\ov c}\{2G^{\ov a\ov c\un f\ov b\un g}+\tilde G^{\ov b\ov c\un g\ov a\un f}+G^{\un f\ov b\ov c\ov a\un g}-G^{\un g\ov b\ov c\ov a\un f}+G^{\un f\ov a\un g\ov b\ov c}-G^{\un g\ov a\un f\ov b\ov c}\}+D^{\ov a}F_{\un g\ov b\ov c}\{G^{\un f\ov b\ov c\un g\un d}-G^{\un g\ov b\ov c\un f\un d}+3G^{\un d\ov c\un g\ov b\un f}\}+G^{\ov a}{}_{\un g\un h}\{-D^{\un f}F^{\un d\un g\un h}+D^{\un g}F^{\un d\un f\un h}\}-2F_{\ov b}{}^{\un f}{}_{\un g}D_{\un h}F^{\un g\ov b}{}_{\ov c}D^{\ov c}F^{\ov a\un d\un h}-D_{\un g}F^{\un d\ov a}{}_{\ov b}G^{\ov b\un g\un f}+2D_{\ov b}F_{\ov c}{}^{\un d}{}_{\un g}G^{\ov b\ov a\un f\ov c\un g}\big)+G^{\un d}{}_{\ov a\un f\ov b\un g}\big(G^{\un f\ov a\ov b\un e\un g}+G^{\un e\ov a\un f\ov b\un g}-G^{\un e\ov b\un f\ov a\un g}+\tfrac{1}{2}G^{\un e\ov b\un g\ov a\un f}-G^{\un f\ov a\un e\ov b\un g}+2G^{\un f\ov a\un g\ov b\un e}+G^{\un f\ov b\un e\ov a\un g}+2G^{\un f\ov b\un g\ov a\un e}+3G^{\un g\ov a\un e\ov b\un f}+\tfrac{3}{2}G^{\un g\ov b\un e\ov a\un f}-3G^{\un g\ov b\un f\ov a\un e}\big)+G_{\un f\ov a\un g\ov b}{}^{\un e}\big(-2G^{\un f\ov a\ov b\un g\un d}+2G^{\un g\ov a\ov b\un f\un d}-4G^{\un f\ov a\un d\ov b\un g}+G^{\un f\ov a\un g\ov b\un d}-G^{\un f\ov b\un g\ov a\un d}+4G^{\un g\ov a\un d\ov b\un f}-G^{\un g\ov a\un f\ov b\un d}+G^{\un g\ov b\un f\ov a\un d}\big)+G_{\ov a\ov b}{}^{\un e}{}_{\ov c\un f}\big(-G^{\ov a\ov b\un d\ov c\un f}+G^{\ov a\ov c\un d\ov b\un f}+2\tilde G^{\ov c\ov b\un d\ov a\un f}-2\tilde G^{\ov c\ov b\un f\ov a\un d}+2G^{\un f\ov c\ov b\ov a\un d}-G^{\un d\ov a\un f\ov c\ov b}+2G^{\un f\ov a\un d\ov c\ov b}\big)+G_{\ov a\ov b\un f\ov c}{}^{\un e}\big(-2G^{\ov a\ov c\un d\ov b\un f}+G^{\ov a\ov c\un f\ov b\un d}-2\tilde G^{\ov c\ov b\un d\ov a\un f}%
+2\tilde G^{\ov c\ov b\un f\ov a\un d}+G^{\un d\ov c\ov b\ov a\un f}+G^{\un d\ov a\un f\ov c\ov b}-4G^{\un f\ov a\un d\ov c\ov b}\big)+G_{\un f\ov a}{}^{\un e}{}_{\ov b\un g}\big(G^{\un d\ov a\ov b\un f\un g}-4G^{\un f\ov a\ov b\un d\un g}+G^{\un f\ov a\un d\ov b\un g}-G^{\un f\ov b\un d\ov a\un g}-2G^{\un g\ov b\un d\ov a\un f}+2G^{\un g\ov b\un f\ov a\un d}\big)+G_{\un f}{}^{\un e}{}_{\un g}\big(-\tfrac{5}{16}G^{\un d\un f\un g}-\tfrac{1}{8}G^{\un d\un g\un f}+\tfrac{3}{8}G^{\un f\un d\un g}-\tfrac{1}{16}G^{\un g\un d\un f}-\tfrac{5}{16}G^{\un g\un f\un d}\big)+F^{\un d}{}_{\un f\un g}\big(G^{\un f}{}_{\ov a\un h\ov b}{}^{\un g}\{-2D^{\un e}F^{\un h\ov a\ov b}+2D^{\un h}F^{\un e\ov a\ov b}\}+G_{\un h}{}^{\un g}{}_{\un i}\{-D^{\un f}F^{\un e\un h\un i}+D^{\un h}F^{\un e\un f\un i}\}\big)+\tilde G_{\ov a\ov b}{}^{\un e}{}_{\ov c\un f}\big(-\tfrac{1}{2}\tilde G^{\ov a\ov b\un d\ov c\un f}+\tfrac{1}{2}G^{\un d\ov a\ov b\ov c\un f}+\tfrac{1}{2}G^{\un d\ov c\un f\ov a\ov b}-G^{\un f\ov c\un d\ov a\ov b}\big)+G_{\un f\ov a\ov b\ov c}{}^{\un e}\big(\tfrac{1}{2}G^{\un d\ov a\ov b\ov c\un f}-G^{\un f\ov a\ov b\ov c\un d}+2G^{\un f\ov a\ov c\ov b\un d}+\tfrac{1}{2}G^{\un d\ov c\un f\ov a\ov b}\big)+G_{\un f\ov a}{}^{\un e}{}_{\ov b\ov c}\big(\tfrac{1}{2}G^{\un d\ov b\ov c\ov a\un f}+\tfrac{1}{2}G^{\un d\ov a\un f\ov b\ov c}-\tfrac{1}{2}G^{\un f\ov a\un d\ov b\ov c}-2G^{\un f\ov b\un d\ov c\ov a}\big)+G_{\un f\un g}{}^{\un e}\big(-\tfrac{3}{16}G^{\un d\un f\un g}+\tfrac{5}{8}G^{\un f\un d\un g}+\tfrac{1}{4}G^{\un f\un g\un d}-\tfrac{1}{4}G^{\un g\un f\un d}\big)+D^{\un d}F_{\un f\ov a\ov b}\big(\tfrac{1}{2}F^{\ov b\un f}{}_{\un g}G^{\ov a\un e\un g}-\tfrac{3}{16}D^{\un f}F_{\un g}{}^{\ov a\ov b}G^{\un e\un g}-\tfrac{1}{16}D_{\un g}F^{\un e\ov a\ov b}G^{\un f\un g}\big)+G_{\un f\ov a\ov b\un g}{}^{\un d}\big(\tfrac{1}{2}G^{\un f\ov a\ov b\un g\un e}%
-\tfrac{1}{2}G^{\un g\ov a\ov b\un f\un e}+2G^{\un e\ov b\un g\ov a\un f}\big)+D_{\un f}F^{\un d}{}_{\un g\un h}G^{\un h}{}_{\un i}\{\tfrac{1}{4}D^{\un f}F^{\un e\un g\un i}-\tfrac{1}{4}D^{\un g}F^{\un e\un f\un i}\}+G_{\ov a\ov b\ov c\ov d}{}^{\un d}\big(-2G^{\ov a\ov b\ov d\ov c\un e}-G^{\ov d\ov b\ov c\ov a\un e}\big)+2F_{\ov a\un f\un g}D^{\ov a}F^{\un e}{}_{\ov b\ov c}G^{\un g\ov c\un d\ov b\un f}+\tfrac{1}{4}D_{\un f}F^{\un d}{}_{\ov a\ov b}D^{\un f}F_{\un g}{}^{\ov a\ov b}G^{\un e\un g}-\tfrac{1}{2}\tilde G_{\ov a\ov b\un f\ov c}{}^{\un e}G^{\un d\ov c\un f\ov a\ov b}\big]$\allowbreak\ 
$+F_{\ov a\un d\un e}\big[F_{\ov b}{}^{\un d}{}_{\un f}\big(G^{\ov b}{}_{\ov c\un g\ov d}{}^{\un f}\{8G^{\ov a\ov c\un e\ov d\un g}-4G^{\ov a\ov d\un e\ov c\un g}-4\tilde G^{\ov c\ov d\un g\ov a\un e}+4G^{\un g\ov c\ov d\ov a\un e}-8G^{\un e\ov a\un g\ov c\ov d}+4G^{\un g\ov a\un e\ov c\ov d}\}+G_{\ov c\un g}{}^{\un f}\{-2G^{\ov a\ov b\un e\ov c\un g}-2\tilde G^{\ov c\ov b\un g\ov a\un e}+2G^{\un g\ov c\ov b\ov a\un e}-4G^{\un e\ov a\un g\ov c\ov b}+2G^{\un g\ov a\un e\ov c\ov b}\}-8G^{\ov a}{}_{\ov c\un g\ov d}{}^{\un f}G^{\un e\ov b\un g\ov c\ov d}\big)+F^{\ov a\un e}{}_{\un f}\big(G_{\ov b\ov c\un g\ov d}{}^{\un f}\{-4G^{\ov b\ov c\un g\ov d\un d}+8\tilde G^{\ov c\ov d\un d\ov b\un g}\}+G_{\un g\ov b\ov c\ov d}{}^{\un f}\{-G^{\un g\ov b\ov c\ov d\un d}-2G^{\un g\ov d\un d\ov b\ov c}\}+G_{\un g\ov b\un h\ov c}{}^{\un d}\{-2G^{\un g\ov c\un h\ov b\un f}+2G^{\un h\ov c\un g\ov b\un f}\}-2\tilde G_{\ov b\ov c}{}^{\un d}{}_{\ov d\un g}\tilde G^{\ov b\ov c\un f\ov d\un g}-\tfrac{1}{2}G_{\ov b\un g}{}^{\un d}G^{\ov b\un g\un f}-G_{\un g\ov b}{}^{\un d}{}_{\ov c\ov d}G^{\un g\ov b\un f\ov c\ov d}\big)+F^{\ov a}{}_{\un f\un g}\big(G^{\un e}{}_{\ov b\ov c\ov d}{}^{\un f}\{-G^{\un g\ov b\ov c\ov d\un d}-2G^{\un g\ov d\un d\ov b\ov c}\}-G^{\un e}{}_{\ov b}{}^{\un f}{}_{\ov c\ov d}G^{\un g\ov b\un d\ov c\ov d}+4G^{\un e}{}_{\ov b\un h\ov c}{}^{\un f}G^{\un g\ov c\un h\ov b\un d}-\tfrac{1}{2}G^{\un e}{}_{\un h}{}^{\un d}G^{\un g\un h\un f}+\tfrac{1}{2}G^{\un e}{}_{\un h}{}^{\un f}G^{\un g\un h\un d}\big)+F_{\ov b\un f\un g}\big(G^{\ov a}{}_{\ov c}{}^{\un e}{}_{\ov d}{}^{\un f}\{-8G^{\ov b\ov c\un g\ov d\un d}+4G^{\un g\ov c\ov d\ov b\un d}+4G^{\un g\ov b\un d\ov c\ov d}\}+\tilde G_{\ov c\ov d}{}^{\un f\ov a\un e}\{-2G^{\un g\ov c\ov d\ov b\un d}-2G^{\un g\ov b\un d\ov c\ov d}\}+4G^{\ov a}{}_{\ov c}{}^{\un e}{}_{\ov d}{}^{\un d}G^{\ov b\ov c\un g\ov d\un f}\big)%
+D_{\un f}F_{\un g\ov b\ov c}\big(4\tilde G^{\ov a\un g\un e}{}_{\un h}G^{\un h\ov b\un f\ov c\un d}+8\tilde G^{\ov a}{}_{\un h}{}^{\un e\un g}G^{\un f\ov b\un h\ov c\un d}\big)+F_{\un f\un g\un h}G^{\ov a\un f\un h}G^{\un e\un g\un d}+2D_{\un f}F_{\un g}{}^{\ov a}{}_{\ov b}\tilde G^{\ov b}{}_{\un h}{}^{\un e\un f}G^{\un g\un h\un d}\big]$\allowbreak\ 
$+\tilde G_{\ov a\un d\un e\un f}\big[G_{\un g\ov b}{}^{\un d}{}_{\ov c}{}^{\un f}\big(-8G^{\ov a\ov b\un g\ov c\un e}-12G^{\ov a\ov c\un e\ov b\un g}+12\tilde G^{\ov b\ov c\un e\ov a\un g}+4G^{\un e\ov c\ov b\ov a\un g}-4G^{\un g\ov c\ov b\ov a\un e}+4G^{\un e\ov a\un g\ov c\ov b}-8G^{\un g\ov a\un e\ov c\ov b}\big)+G_{\un g\ov b}{}^{\un e}{}_{\ov c}{}^{\un f}\big(-4G^{\ov a\ov c\un d\ov b\un g}+4\tilde G^{\ov b\ov c\un d\ov a\un g}-4\tilde G^{\ov b\ov c\un g\ov a\un d}-4G^{\un d\ov b\ov c\ov a\un g}+4G^{\un g\ov b\ov c\ov a\un d}-4G^{\un d\ov a\un g\ov b\ov c}+4G^{\un g\ov a\un d\ov b\ov c}\big)+G^{\un e}{}_{\ov b\un g\ov c}{}^{\un d}\big(4G^{\ov a\ov b\un g\ov c\un f}+4G^{\ov a\ov c\un f\ov b\un g}-4G^{\un g\ov a\un f\ov b\ov c}\big)+G_{\un g\ov b}{}^{\un f}{}_{\ov c}{}^{\un d}\big(4G^{\un e\ov b\ov c\ov a\un g}+4G^{\un e\ov a\un g\ov b\ov c}-8G^{\un g\ov a\un e\ov b\ov c}\big)+G_{\un g\ov b}{}^{\un e}{}_{\ov c}{}^{\un d}\big(-8G^{\ov a\ov b\un g\ov c\un f}-8G^{\ov a\ov c\un f\ov b\un g}\big)-4G^{\ov a}{}_{\ov b\un g\ov c}{}^{\un d}G^{\un e\ov b\un g\ov c\un f}-4G^{\ov a}{}_{\ov b\un g\ov c}{}^{\un e}G^{\un d\ov b\un g\ov c\un f}-G^{\ov a}{}_{\un g}{}^{\un e}G^{\un g\un d\un f}-G^{\ov a}{}_{\un g}{}^{\un f}G^{\un g\un e\un d}-2G_{\ov b\un g}{}^{\un d}G^{\un e\ov b\un g\ov a\un f}\big]$
\end{flushleft}

\medskip\noindent\textit{Terms with 7 fluxes and 1 derivative (658 terms).}\nopagebreak
\begin{flushleft}\scriptsize
$G_{\ov a\un d\ov b\un e}\big[F_{\un f\ov c\ov d}\big(G^{\ov b\un f\ov c}{}_{\un g}\{-16G^{\un d\ov a\ov d\un e\un g}+32G^{\un d\ov a\un e\ov d\un g}-32G^{\un d\ov a\un g\ov d\un e}-16G^{\un e\ov d\un d\ov a\un g}+24G^{\un e\ov d\un g\ov a\un d}+16G^{\un g\ov a\un d\ov d\un e}+32G^{\un g\ov d\un d\ov a\un e}-16G^{\un g\ov d\un e\ov a\un d}\}+F^{\un e}{}_{\un g\un h}\{F^{\un h\ov a\ov b}\big[-5G^{\un d\ov d\un f\ov c\un g}-6G^{\un f\ov c\un d\ov d\un g}-G^{\un g\ov d\un f\ov c\un d}\big]-8F^{\un f\ov b\ov c}G^{\un g\ov a\un d\ov d\un h}+8D^{\un d}F^{\un f\ov b\ov d}G^{\ov a\un h\ov c\un g}+40D^{\un f}F^{\un d\ov a\ov d}G^{\ov b\un h\ov c\un g}\}+F_{\ov e}{}^{\un e}{}_{\un g}\{F^{\un f\ov b\ov c}\big[-28G^{\ov e\ov a\un g\ov d\un d}+8G^{\ov e\ov d\un g\ov a\un d}\big]-2D^{\ov e}F^{\ov b\un f\un g}G^{\ov c\ov d\ov a\un d}-4D^{\ov e}F^{\ov d\un d\un g}G^{\ov a\ov b\ov c\un f}+12D^{\un d}F^{\un f\ov b\ov d}G^{\ov a\ov c\ov e\un g}\}+\tilde G^{\ov b\un f\un e}{}_{\un g}\{8G^{\ov a\ov d\un g\ov c\un d}-4\tilde G^{\ov c\ov d\un g\ov a\un d}+2G^{\un g\ov c\ov d\ov a\un d}-4G^{\un d\ov a\un g\ov c\ov d}+2G^{\un g\ov a\un d\ov c\ov d}\}+G^{\ov c}{}_{\ov e}{}^{\ov b\un f}\{16G^{\ov a\ov d\un e\ov e\un d}-8\tilde G^{\ov e\ov d\un e\ov a\un d}+4G^{\un e\ov e\ov d\ov a\un d}+4G^{\un e\ov a\un d\ov e\ov d}\}+G^{\ov b\un e\ov c}{}_{\un g}\{40G^{\un d\ov a\ov d\un g\un f}+12G^{\un d\ov d\un f\ov a\un g}+8G^{\un d\ov d\un g\ov a\un f}-28G^{\un f\ov a\un d\ov d\un g}\}+G^{\ov b}{}_{\un g}{}^{\ov c\un e}\{-48G^{\un d\ov a\un f\ov d\un g}-16G^{\un d\ov d\un g\ov a\un f}-40G^{\un f\ov d\un g\ov a\un d}+20G^{\un g\ov d\un f\ov a\un d}\}+G^{\ov b\un e\un f}{}_{\un g}\{-6\tilde G^{\ov c\ov d\un g\ov a\un d}+6G^{\un g\ov c\ov d\ov a\un d}-6G^{\un d\ov a\un g\ov c\ov d}+6G^{\un g\ov a\un d\ov c\ov d}\}%
+G^{\ov b}{}_{\un g}{}^{\ov c\un f}\{32G^{\un d\ov a\un g\ov d\un e}-12G^{\un e\ov d\un g\ov a\un d}-20G^{\un g\ov a\un d\ov d\un e}\}+G^{\ov b}{}_{\un g}{}^{\un e\un f}\{-8\tilde G^{\ov c\ov d\un g\ov a\un d}+4G^{\un g\ov c\ov d\ov a\un d}+4G^{\un g\ov a\un d\ov c\ov d}\}+F_{\un g}{}^{\ov a\ov b}\{-4F^{\un d\un f}{}_{\un h}G^{\un e\ov d\un g\ov c\un h}+2D^{\ov d}F^{\un e\un g}{}_{\un h}G^{\ov c\un f\un d\un h}\}+D_{\un g}F^{\un f\ov d}{}_{\ov e}\{-4F^{\ov b\un d\un g}G^{\ov c\ov e\ov a\un e}+2F^{\ov b\un e\un g}G^{\ov c\ov e\ov a\un d}\}+G^{\ov a\ov b}{}_{\ov e}{}^{\un d}\{-4G^{\ov e\ov c\un f\ov d\un e}+8G^{\un f\ov e\ov c\ov d\un e}\}+G^{\ov a\ov b}{}_{\ov e\un g}\{4F^{\ov c\un e\un f}D^{\ov d}F^{\ov e\un d\un g}+4F^{\ov c\un f\un g}D^{\ov d}F^{\ov e\un d\un e}\}+G^{\ov c\ov d}{}_{\ov e}{}^{\un e}\{2G^{\ov e\ov a\un f\ov b\un d}-2G^{\ov e\ov b\un f\ov a\un d}\}+G^{\ov c}{}_{\ov e}{}^{\ov b\un d}\{24G^{\ov a\ov d\un e\ov e\un f}-4G^{\ov a\ov d\un f\ov e\un e}\}+G^{\ov c}{}_{\ov e}{}^{\ov b\un e}\{-16G^{\ov a\ov d\un d\ov e\un f}+10G^{\ov a\ov d\un f\ov e\un d}\}+G^{\ov a\un e\ov b}{}_{\un g}\{8G^{\un d\ov d\un f\ov c\un g}+12G^{\un f\ov c\un d\ov d\un g}\}+G^{\ov a}{}_{\un g}{}^{\ov b\un e}\{-8G^{\un d\ov d\un f\ov c\un g}-12G^{\un f\ov c\un d\ov d\un g}\}+G^{\ov c}{}_{\un g}{}^{\ov d\un e}\{6G^{\un d\ov a\ov b\un g\un f}-4G^{\un g\ov b\un f\ov a\un d}\}+G^{\ov b\un d\un f}{}_{\un g}\{8\tilde G^{\ov c\ov d\un g\ov a\un e}+4G^{\un e\ov a\un g\ov c\ov d}\}+G^{\ov d\un f\un e}{}_{\un g}\{-8G^{\un d\ov c\un g\ov a\ov b}+4G^{\un g\ov c\un d\ov a\ov b}\}+G_{\un g}{}^{\ov c\ov d\un e\un f}\{2G^{\ov a\un d\ov b\un g}-2G^{\ov a\un g\ov b\un d}\}-4F^{\un f\ov b\ov d}F_{\un g}{}^{\ov a}{}_{\ov e}G^{\un d\ov e\un g\ov c\un e}-28F_{\un g}{}^{\ov b}{}_{\ov e}D^{\un d}F^{\un f\ov a\ov d}G^{\ov c\un e\ov e\un g}%
-G^{\ov a\ov c\ov d\ov b\un f}G^{\un d\un e}-16G^{\ov a}{}_{\ov e}{}^{\ov d\ov b\un f}G^{\ov c\un e\ov e\un d}-4G_{\ov e}{}^{\ov c\ov d\ov b\un f}G^{\ov a\un d\ov e\un e}+8G^{\ov a\ov b}{}_{\ov e}{}^{\un e}G^{\un f\ov c\un d\ov d\ov e}-4G^{\ov a\ov c}{}_{\ov e}{}^{\un e}G^{\ov e\ov d\un f\ov b\un d}-2G^{\ov c\ov d\ov b\un d}G^{\ov a\un e\un f}+G^{\ov c\ov d\ov b\un e}G^{\ov a\un d\un f}-24G^{\ov d}{}_{\ov e}{}^{\ov b\un d}G^{\ov a\ov e\un f\ov c\un e}+20G^{\ov d}{}_{\ov e}{}^{\ov b\un e}G^{\ov a\ov e\un f\ov c\un d}+8G^{\ov a\ov c\un f\ov d}{}_{\un g}\tilde G^{\ov b\un g\un d\un e}-2G^{\ov a\ov d\un d\ov c}{}_{\un g}\tilde G^{\ov b\un e\un f\un g}+4G^{\ov a\ov d\un e\ov c}{}_{\un g}\tilde G^{\ov b\un d\un f\un g}+8\tilde G^{\ov c\ov d\un e\ov b}{}_{\un g}G^{\ov a\un d\un f\un g}+24G^{\ov a\un d\ov c}{}_{\un g}G^{\un f\ov b\ov d\un g\un e}-24G^{\ov b\un d\ov c}{}_{\un g}G^{\un e\ov a\ov d\un g\un f}+24G^{\ov b}{}_{\un g}{}^{\ov c\un d}G^{\un f\ov a\ov d\un e\un g}+32G^{\ov b}{}_{\un g}{}^{\ov d\un e}G^{\un d\ov a\ov c\un g\un f}+4G^{\ov c}{}_{\un g}{}^{\ov d\un d}G^{\un g\ov b\un f\ov a\un e}\big)+F_{\un f}{}^{\ov b}{}_{\ov c}\big(F_{\ov d}{}^{\un e}{}_{\un g}\{F^{\un d\ov a}{}_{\ov e}\big[6\tilde G^{\ov e\ov c\un f\ov d\un g}-16G^{\un f\ov e\ov c\ov d\un g}-12G^{\un f\ov d\un g\ov e\ov c}\big]+F^{\ov d\un g}{}_{\un h}\big[28G^{\un d\ov a\un f\ov c\un h}-2G^{\un h\ov c\un f\ov a\un d}\big]+16F^{\un d\un f}{}_{\un h}G^{\ov d\ov a\un g\ov c\un h}+4D^{\ov d}F^{\un f\un g}{}_{\un h}G^{\ov a\un d\ov c\un h}-18D_{\un h}F^{\un f\ov a\ov c}G^{\ov d\un g\un d\un h}\}+G^{\ov c\un f}{}_{\ov d\un g}\{-28G^{\un d\ov a\un e\ov d\un g}+40G^{\un d\ov a\un g\ov d\un e}+8G^{\un d\ov d\un e\ov a\un g}+8G^{\un e\ov d\un d\ov a\un g}-20G^{\un e\ov d\un g\ov a\un d}-56G^{\un g\ov d\un d\ov a\un e}%
+28G^{\un g\ov d\un e\ov a\un d}\}+\tilde G_{\ov d\un g}{}^{\un e\un f}\{-4G^{\ov d\ov a\un g\ov c\un d}+4G^{\ov d\ov c\un g\ov a\un d}+4\tilde G^{\ov a\ov c\un d\ov d\un g}-4G^{\un d\ov a\ov c\ov d\un g}-4G^{\un d\ov d\un g\ov a\ov c}+4G^{\un g\ov d\un d\ov a\ov c}\}+G^{\un e}{}_{\un g}\{4G^{\un d\ov a\ov c\un g\un f}+8G^{\un d\ov a\un f\ov c\un g}+4G^{\un d\ov c\un f\ov a\un g}+4G^{\un f\ov c\un g\ov a\un d}-\tfrac{3}{2}G^{\un g\ov c\un f\ov a\un d}\}+G^{\un f}{}_{\un g}\{4G^{\un d\ov a\ov c\un e\un g}+8G^{\un d\ov a\un g\ov c\un e}+4G^{\un d\ov c\un g\ov a\un e}-2G^{\un e\ov c\un g\ov a\un d}+3G^{\un g\ov c\un e\ov a\un d}\}+G_{\ov d\ov e}{}^{\ov c\un f}\{8G^{\ov a\ov e\un d\ov d\un e}+4\tilde G^{\ov d\ov e\un e\ov a\un d}-2G^{\un e\ov d\ov e\ov a\un d}-2G^{\un e\ov a\un d\ov d\ov e}\}+G_{\ov d}{}^{\ov c}{}_{\un g}{}^{\ov a\un d}\{24G^{\ov d\un e\un f\un g}-24G^{\ov d\un f\un e\un g}-12\tilde G^{\ov d\un e\un f\un g}+8\tilde G^{\ov d\un f\un e\un g}\}+G^{\un d}{}_{\ov d\un g}{}^{\ov a\ov c}\{-16G^{\ov d\un e\un f\un g}+16G^{\ov d\un f\un e\un g}-16G^{\ov d\un g\un e\un f}-8\tilde G^{\ov d\un f\un e\un g}\}+G^{\un d}{}_{\un g}\{2G^{\un g\ov a\ov c\un e\un f}-2G^{\un e\ov c\un f\ov a\un g}+4G^{\un f\ov c\un e\ov a\un g}+3G^{\un g\ov c\un f\ov a\un e}\}+F^{\un e\un f}{}_{\un g}\{F_{\un h}{}^{\ov a}{}_{\ov d}\big[8G^{\un d\ov d\ov c\un g\un h}-8G^{\un d\ov d\un h\ov c\un g}\big]+4F^{\un g}{}_{\un h\un i}G^{\un h\ov a\un d\ov c\un i}\}+F_{\ov d\un g\un h}\{D^{\un g}F^{\un f\ov a\ov c}\big[-4G^{\ov d\un e\un d\un h}+4G^{\ov d\un h\un d\un e}\big]-16F^{\un d\un e\un f}G^{\ov d\ov a\un h\ov c\un g}\}+G_{\ov d}{}^{\ov a\un e\ov c}{}_{\un g}\{8\tilde G^{\ov d\un d\un f\un g}-8\tilde G^{\ov d\un f\un d\un g}+8\tilde G^{\ov d\un g\un d\un f}\}+G_{\ov d}{}^{\un d\un e}{}_{\un g}\{-24G^{\ov d\ov a\un f\ov c\un g}%
-24G^{\ov d\ov c\un g\ov a\un f}\}+G_{\ov d\un g}{}^{\un d\un e}\{24G^{\ov d\ov a\un g\ov c\un f}-8\tilde G^{\ov a\ov c\un f\ov d\un g}\}+G_{\ov d\un g}{}^{\un e\un f}\{-24G^{\un d\ov a\ov c\ov d\un g}+8G^{\un g\ov d\un d\ov a\ov c}\}+\tilde G_{\ov d}{}^{\un e\un d}{}_{\un g}\{8G^{\un f\ov d\un g\ov a\ov c}-8G^{\un g\ov d\un f\ov a\ov c}\}+4F^{\un d}{}_{\ov d\ov e}D_{\un g}F^{\un f\ov a\ov c}G^{\ov d\un g\ov e\un e}-4F^{\un e}{}_{\un g\un h}F^{\un f\un h}{}_{\un i}G^{\un g\ov a\un d\ov c\un i}-4G^{\ov c}{}_{\ov d\ov e}{}^{\un e}G^{\ov e\ov d\un f\ov a\un d}-8G_{\ov d}{}^{\ov a\un d\ov c}{}_{\un g}\tilde G^{\ov d\un e\un f\un g}-8G_{\ov d}{}^{\ov a}{}_{\un g}{}^{\ov c\un d}\tilde G^{\ov d\un f\un e\un g}-24G_{\ov d}{}^{\ov c}{}_{\un g}{}^{\ov a\un e}G^{\ov d\un d\un f\un g}+2G^{\ov a\un d\ov c}{}_{\un g}G^{\un f\un e\un g}-4G^{\ov a}{}_{\un g}{}^{\ov c\un f}G^{\un e\un g\un d}+8G^{\ov a}{}_{\un g\ov d}{}^{\un d}G^{\un e\ov c\un f\ov d\un g}-4G^{\ov a\un d}{}_{\un g}\tilde G^{\ov c\un g\un e\un f}+4G^{\ov a\un f}{}_{\un g}\tilde G^{\ov c\un g\un d\un e}+4G^{\ov c\un f}{}_{\un g}G^{\ov a\un d\un e\un g}+16G_{\ov d}{}^{\un e\un f}{}_{\un g}G^{\un g\ov d\un d\ov a\ov c}\big)+F_{\ov c}{}^{\un e}{}_{\un f}\big(F^{\ov c\un f}{}_{\un g}\{2F^{\ov b\un g}{}_{\un h}G^{\ov a\un d\un h}-4F_{\un h}{}^{\ov a}{}_{\ov d}G^{\un d\ov d\un h\ov b\un g}+4F_{\ov d}{}^{\un g}{}_{\un h}G^{\ov d\ov a\un d\ov b\un h}-4D^{\ov b}F^{\un d}{}_{\ov d\ov e}G^{\ov d\ov e\ov a\un g}-4D^{\un d}F^{\un g}{}_{\un h\un i}G^{\ov a\un h\ov b\un i}+20D^{\un d}F_{\un h}{}^{\ov a}{}_{\ov d}G^{\ov b\un g\ov d\un h}+4D^{\un d}F_{\un h}{}^{\ov b}{}_{\ov d}G^{\ov a\un h\ov d\un g}-4D^{\un g}F_{\un h}{}^{\ov a}{}_{\ov d}G^{\ov b\un d\ov d\un h}+2D^{\un g}F_{\un h}{}^{\ov b}{}_{\ov d}G^{\ov a\un d\ov d\un h}-2D_{\un h}F^{\un d\ov a\ov b}G^{\un g\un h}%
-4D_{\ov d}F_{\un h}{}^{\ov a\ov b}G^{\ov d\un h\un d\un g}\}+F_{\ov d}{}^{\un f}{}_{\un g}\{F^{\ov d\un g}{}_{\un h}\big[4G^{\un d\ov a\ov b\ov c\un h}+4G^{\un d\ov c\un h\ov a\ov b}\big]+F^{\un d\ov a}{}_{\ov e}\big[4G^{\ov c\ov e\ov b\ov d\un g}+4G^{\ov d\ov e\ov b\ov c\un g}\big]+F^{\un d\ov b}{}_{\ov e}\big[4G^{\ov c\ov a\ov e\ov d\un g}+4G^{\ov d\ov a\ov e\ov c\un g}\big]-4D^{\ov d}F^{\un g\ov c}{}_{\ov e}G^{\ov a\ov b\ov e\un d}+4D^{\un d}F^{\ov d\un g}{}_{\un h}G^{\ov a\ov b\ov c\un h}\}+G^{\ov a\ov b}{}_{\ov d\un g}\{8G^{\un f\ov c\ov d\un d\un g}-4G^{\un d\ov d\un g\ov c\un f}+16G^{\un f\ov c\un g\ov d\un d}-8G^{\un g\ov c\un f\ov d\un d}+8G^{\un g\ov d\un d\ov c\un f}\}+G^{\un d}{}_{\un g}\{2G^{\ov c\ov a\un f\ov b\un g}-2\tilde G^{\ov a\ov b\un g\ov c\un f}+G^{\un g\ov a\ov b\ov c\un f}-4G^{\un f\ov c\un g\ov a\ov b}+G^{\un g\ov c\un f\ov a\ov b}\}+F_{\un g}{}^{\ov a\ov b}\{-2F^{\un d\un g}{}_{\un h}G^{\ov c\un f\un h}-8D^{\un d}F_{\un h}{}^{\ov c}{}_{\ov d}G^{\ov d\un h\un f\un g}+12D^{\un f}F_{\un h}{}^{\ov c}{}_{\ov d}G^{\ov d\un h\un d\un g}-4D_{\un h}F^{\un f\ov c}{}_{\ov d}\tilde G^{\ov d\un g\un d\un h}\}+G^{\un f}{}_{\un g}\{4G^{\un d\ov a\ov b\ov c\un g}-8G^{\un d\ov a\ov c\ov b\un g}+8G^{\un d\ov a\un g\ov b\ov c}-G^{\un g\ov c\un d\ov a\ov b}\}+G^{\un d\ov a}{}_{\un g}{}^{\ov b}{}_{\un h}\{-24G^{\ov c\un f\un g\un h}-24G^{\ov c\un h\un f\un g}-4\tilde G^{\ov c\un f\un g\un h}\}+G^{\un f\ov b}{}_{\un g}{}^{\ov a}{}_{\un h}\{-16G^{\ov c\un d\un g\un h}-16G^{\ov c\un h\un d\un g}+8\tilde G^{\ov c\un d\un g\un h}\}+F^{\un d\ov b}{}_{\ov d}\{4D^{\ov c}F^{\un f}{}_{\un g\un h}G^{\ov a\un h\ov d\un g}+16D_{\un g}F^{\un f\ov c}{}_{\ov e}G^{\ov a\ov d\ov e\un g}\}+G_{\ov d}{}^{\ov a\ov b\ov c}{}_{\un g}\{-8G^{\ov d\un d\un f\un g}+8G^{\ov d\un f\un d\un g}\}%
+G_{\ov d\ov e}{}^{\ov a\un d}\{2G^{\ov b\ov d\ov e\ov c\un f}+2G^{\ov c\ov d\ov e\ov b\un f}\}-16F^{\un d\ov a}{}_{\ov d}D_{\un g}F^{\un f\ov c}{}_{\ov e}G^{\ov b\ov d\ov e\un g}-4F_{\un g\un h\un i}D^{\un d}F^{\ov c\un f\un g}G^{\ov a\un h\ov b\un i}-4G^{\ov a}{}_{\ov d\ov e}{}^{\ov c\un f}G^{\ov d\ov e\ov b\un d}-2G^{\ov a\ov b\ov c}{}_{\un g}G^{\un f\un g\un d}-24G^{\ov c\ov a\un f}{}_{\ov d\un g}G^{\ov b\un g\ov d\un d}-2G^{\ov c}{}_{\ov d\un g}{}^{\ov a\un d}G^{\ov b\un f\ov d\un g}-8G^{\ov c}{}_{\ov d\un g}{}^{\ov b\un d}G^{\ov a\un g\ov d\un f}-2G^{\ov c}{}_{\ov d\un g}{}^{\ov b\un f}G^{\ov a\un d\ov d\un g}+12G^{\ov c}{}_{\un g}{}^{\un f}{}_{\un h}G^{\un g\ov b\un h\ov a\un d}+4\tilde G^{\ov c\un f}{}_{\un g\un h}G^{\un d\ov b\un g\ov a\un h}\big)+F_{\ov c\un f\un g}\big(G^{\ov b\un e}{}_{\ov d}{}^{\un f}\{-20G^{\ov c\ov d\un g\ov a\un d}-18\tilde G^{\ov a\ov d\un d\ov c\un g}+20G^{\un d\ov a\ov d\ov c\un g}+16G^{\un d\ov c\un g\ov a\ov d}-24G^{\un g\ov c\un d\ov a\ov d}\}+G^{\un d\ov a}{}_{\un h}{}^{\ov b\un f}\{24G^{\ov c\un e\un g\un h}-24G^{\ov c\un g\un e\un h}+24G^{\ov c\un h\un e\un g}-8\tilde G^{\ov c\un e\un g\un h}-8\tilde G^{\ov c\un h\un e\un g}\}+G^{\ov b\un d}{}_{\ov d}{}^{\un f}\{24\tilde G^{\ov a\ov d\un e\ov c\un g}-12G^{\un e\ov a\ov d\ov c\un g}-12G^{\un e\ov c\un g\ov a\ov d}\}+G^{\ov c\un g\un d}{}_{\un h}\{-2F_{\un i}{}^{\ov a\ov b}D^{\un h}F^{\un e\un f\un i}+12G^{\un h\ov a\un e\ov b\un f}+6G^{\un h\ov b\un e\ov a\un f}\}+G^{\un f}{}_{\un h}\{-4F^{\ov b\un d\un g}D^{\ov a}F^{\ov c\un e\un h}+2F^{\ov b\un e\un g}D^{\ov a}F^{\ov c\un d\un h}+2F^{\un d\un e\un h}D^{\ov c}F^{\un g\ov a\ov b}\}+D^{\ov c}F_{\ov d}{}^{\un e\un g}\{-4F^{\ov d\un f}{}_{\un h}G^{\ov a\un d\ov b\un h}+4F^{\un d\ov b}{}_{\ov e}G^{\ov a\ov e\ov d\un f}\}+G^{\ov c\ov a\un g}{}_{\ov d}{}^{\un f}\{24G^{\ov b\un d\ov d\un e}%
-12G^{\ov b\un e\ov d\un d}\}+G^{\un g\ov b}{}_{\un h}{}^{\ov a\un f}\{8\tilde G^{\ov c\un e\un d\un h}-8\tilde G^{\ov c\un h\un d\un e}\}-8F_{\un h}{}^{\ov a\ov b}D^{\ov c}F_{\ov d}{}^{\un d\un g}G^{\ov d\un e\un f\un h}-8G_{\ov d}{}^{\ov a\ov b\ov c\un g}G^{\ov d\un d\un e\un f}-2G^{\ov a\ov b\ov c\un e}G^{\un g\un d\un f}-12G^{\ov a}{}_{\ov d}{}^{\ov c\un g}G^{\un e\ov b\un d\ov d\un f}-2G^{\ov c\ov a\un g\ov b\un f}G^{\un d\un e}-2G^{\ov a\un d\ov b\un f}G^{\ov c\un g\un e}-2G^{\ov a\un d\ov b\un g}G^{\ov c\un e\un f}+2G^{\ov a\un e\ov b\un g}G^{\ov c\un d\un f}+4G^{\ov c}{}_{\un h}{}^{\un d\un g}G^{\un f\ov b\un e\ov a\un h}+4\tilde G^{\ov c\un e\un g}{}_{\un h}G^{\un h\ov a\un d\ov b\un f}\big)+G^{\ov b}{}_{\un f\ov c\un g}\big(F^{\un f\un g}{}_{\un h}\{-8G^{\un d\ov a\ov c\un e\un h}-16G^{\un h\ov a\ov c\un e\un d}+24G^{\un d\ov a\un e\ov c\un h}-8G^{\un e\ov c\un d\ov a\un h}+24G^{\un h\ov c\un d\ov a\un e}-12G^{\un h\ov c\un e\ov a\un d}\}+F^{\un d\ov a}{}_{\ov d}\{-16G^{\un e\ov d\ov c\un f\un g}+8G^{\un f\ov d\ov c\un e\un g}+24G^{\un g\ov d\ov c\un e\un f}-16G^{\un g\ov c\un f\ov d\un e}\}+F^{\un e\un f}{}_{\un h}\{8F_{\un i}{}^{\ov a\ov c}D^{\un d}F^{\un g\un h\un i}-16G^{\un d\ov a\ov c\un h\un g}-32G^{\un d\ov a\un g\ov c\un h}+10G^{\un h\ov c\un g\ov a\un d}\}+F^{\un e\ov c}{}_{\ov d}\{-32G^{\un d\ov a\un f\ov d\un g}+24G^{\un f\ov a\un d\ov d\un g}-8G^{\un f\ov d\un g\ov a\un d}\}+F^{\un e\un g}{}_{\un h}\{-24G^{\un d\ov a\un f\ov c\un h}+16G^{\un f\ov a\un d\ov c\un h}+8G^{\un h\ov a\un d\ov c\un f}\}+D_{\ov d}F^{\un g\ov a\ov c}\{-24G^{\ov d\un d\un e\un f}+8\tilde G^{\ov d\un d\un e\un f}-8\tilde G^{\ov d\un e\un d\un f}\}+8F^{\un d\ov c}{}_{\ov d}G^{\un g\ov a\ov d\un e\un f}-12F^{\un d\un e}{}_{\un h}G^{\un h\ov c\un g\ov a\un f}+2F^{\un e\ov a\ov c}G^{\un f\un g\un d}%
-6F^{\un f\ov a\ov c}G^{\un e\un g\un d}+6D^{\un d}F^{\un g\ov a\ov c}G^{\un e\un f}+8D^{\un g}F^{\un e\un f}{}_{\un h}G^{\ov a\un d\ov c\un h}\big)+G_{\ov c\un f\ov d\un g}\big(F^{\ov b\un e\un g}\{16G^{\ov a\ov d\un d\ov c\un f}+12\tilde G^{\ov c\ov d\un f\ov a\un d}-16G^{\un f\ov c\ov d\ov a\un d}+12G^{\un d\ov a\un f\ov c\ov d}-12G^{\un f\ov a\un d\ov c\ov d}\}+F^{\ov b\un d\un g}\{-24G^{\ov a\ov d\un e\ov c\un f}-16\tilde G^{\ov c\ov d\un f\ov a\un e}-8G^{\un e\ov a\un f\ov c\ov d}\}+D^{\ov a}F^{\un d\ov c\ov d}\{16G^{\ov b\un f\un e\un g}+8\tilde G^{\ov b\un g\un e\un f}\}+D^{\ov b}F^{\un d\ov c\ov d}\{16G^{\ov a\un e\un f\un g}+8\tilde G^{\ov a\un f\un e\un g}\}+D^{\un g}F^{\un d\ov a\ov d}\{-48G^{\ov b\un e\ov c\un f}+56G^{\ov b\un f\ov c\un e}\}-16F^{\ov a\un d\un g}\tilde G^{\ov c\ov d\un e\ov b\un f}+16F^{\ov a\un e\un g}\tilde G^{\ov c\ov d\un d\ov b\un f}+4F^{\un d\ov c\ov d}F_{\un h}{}^{\ov a\ov b}D^{\un g}F^{\un e\un f\un h}+8F^{\un d\un e\un f}G^{\ov a\ov c\ov d\ov b\un g}-2D^{\ov a}F^{\un d\un f\un g}G^{\ov c\ov d\ov b\un e}-16D^{\ov a}F^{\un e\ov c\ov d}G^{\ov b\un f\un d\un g}+4D^{\ov a}F^{\un e\un f\un g}G^{\ov c\ov d\ov b\un d}-12D^{\ov b}F^{\un e\ov c\ov d}G^{\ov a\un d\un f\un g}-8D^{\ov b}F^{\un f\ov c\ov d}G^{\ov a\un d\un e\un g}+8D^{\un e}F^{\un f\ov a\ov c}G^{\ov b\un g\ov d\un d}\big)+G_{\ov c\un f}{}^{\un e}{}_{\un g}\big(F^{\un d\ov a}{}_{\ov d}\{-24G^{\ov c\ov b\un g\ov d\un f}+12\tilde G^{\ov d\ov b\un g\ov c\un f}-8G^{\un g\ov d\ov b\ov c\un f}+12G^{\un f\ov c\un g\ov d\ov b}-8G^{\un g\ov c\un f\ov d\ov b}\}+F^{\un d\ov b}{}_{\ov d}\{-24G^{\ov c\ov d\un g\ov a\un f}+12\tilde G^{\ov a\ov d\un g\ov c\un f}-8G^{\un g\ov a\ov d\ov c\un f}+12G^{\un f\ov c\un g\ov a\ov d}-8G^{\un g\ov c\un f\ov a\ov d}\}+F^{\un d\un g}{}_{\un h}\{-8G^{\ov c\ov b\un h\ov a\un f}%
-4G^{\un h\ov a\ov b\ov c\un f}+8G^{\un f\ov c\un h\ov a\ov b}-4G^{\un h\ov c\un f\ov a\ov b}\}+F^{\un f\un g}{}_{\un h}\{8G^{\ov c\ov a\un h\ov b\un d}-8G^{\ov c\ov b\un h\ov a\un d}+8G^{\un d\ov c\un h\ov a\ov b}-4G^{\un h\ov c\un d\ov a\ov b}\}+8D^{\ov c}F_{\ov d}{}^{\un d\un g}G^{\ov a\ov b\ov d\un f}+12D^{\un f}F^{\un d\ov a}{}_{\ov d}G^{\ov b\ov d\ov c\un g}+4D^{\un g}F^{\un f\ov c}{}_{\ov d}G^{\ov a\ov b\ov d\un d}\big)+G_{\ov c\ov d\ov e\un f}\big(F^{\un e\ov c\ov d}\{-2G^{\ov e\ov a\un f\ov b\un d}+2G^{\ov e\ov b\un f\ov a\un d}+2\tilde G^{\ov a\ov b\un d\ov e\un f}-2G^{\un d\ov a\ov b\ov e\un f}-2G^{\un d\ov e\un f\ov a\ov b}+2G^{\un f\ov e\un d\ov a\ov b}\}+F^{\ov b\un d\un f}\{4G^{\ov a\ov c\ov d\ov e\un e}+4G^{\ov e\ov c\ov d\ov a\un e}\}+F^{\ov b\un e\un f}\{-2G^{\ov a\ov c\ov d\ov e\un d}-2G^{\ov e\ov c\ov d\ov a\un d}\}+G^{\ov c\ov d\ov b\un f}\{-4D^{\un d}F^{\un e\ov a\ov e}+2D^{\un e}F^{\un d\ov a\ov e}\}-16F^{\un f\ov a\ov b}G^{\un e\ov c\un d\ov d\ov e}-8D^{\ov b}F^{\un e\ov c\ov d}G^{\ov a\un f\ov e\un d}-4D^{\ov e}F^{\ov c\un d\un f}G^{\ov a\ov b\ov d\un e}-6D^{\un d}F^{\un f\ov a\ov e}G^{\ov c\ov d\ov b\un e}+2D^{\un e}F^{\un d\ov c\ov d}G^{\ov a\ov b\ov e\un f}+2D^{\un e}F^{\un f\ov c\ov d}G^{\ov a\ov b\ov e\un d}+6D^{\un f}F^{\un e\ov b\ov e}G^{\ov c\ov d\ov a\un d}\big)+F^{\un e}{}_{\un f\un g}\big(G^{\un g}{}_{\un h}\{2G^{\un f\ov a\un d\ov b\un h}-2G^{\un h\ov a\un f\ov b\un d}+2G^{\un h\ov b\un f\ov a\un d}\}+F^{\un g\ov a\ov b}D_{\un h}F_{\ov c}{}^{\un f}{}_{\un i}\big[2G^{\ov c\un h\un d\un i}-2G^{\ov c\un i\un d\un h}\big]+G_{\ov c\ov d}{}^{\ov b\un d}\{16G^{\ov a\ov c\un f\ov d\un g}+4\tilde G^{\ov c\ov d\un f\ov a\un g}\}+G_{\ov c\un h}{}^{\un d\un f}\{16G^{\ov c\ov a\un h\ov b\un g}-12\tilde G^{\ov a\ov b\un g\ov c\un h}\}+G^{\un f}{}_{\un h}\{-4G^{\un d\ov a\un h\ov b\un g}%
+G^{\un h\ov a\un d\ov b\un g}\}+2G^{\ov a\ov b}{}_{\ov c}{}^{\un d}G^{\ov c\un f\un g}-4G_{\ov c\ov d}{}^{\ov a\un d}\tilde G^{\ov c\ov d\un f\ov b\un g}+8G_{\ov c}{}^{\ov a\un d\ov b}{}_{\un h}G^{\ov c\un f\un g\un h}-4G^{\ov a\un g}{}_{\un h}G^{\ov b\un d\un f\un h}+4G^{\ov b\un d}{}_{\un h}G^{\ov a\un g\un f\un h}+4G^{\ov b\un g}{}_{\un h}G^{\ov a\un d\un f\un h}\big)+F^{\un d\un e}{}_{\un f}\big(G_{\ov c\un g}{}^{\un f}{}_{\un h}\{-8G^{\ov c\ov b\un h\ov a\un g}+2\tilde G^{\ov a\ov b\un h\ov c\un g}-2G^{\un h\ov a\ov b\ov c\un g}+2G^{\un g\ov c\un h\ov a\ov b}-2G^{\un h\ov c\un g\ov a\ov b}\}+G^{\ov a}{}_{\ov c\ov d\un g}\{16\tilde G^{\ov c\ov b\un f\ov d\un g}-8G^{\un f\ov c\ov b\ov d\un g}-8G^{\un f\ov d\un g\ov c\ov b}+16G^{\un g\ov d\un f\ov c\ov b}\}+G_{\ov c\ov d}{}^{\ov b}{}_{\un g}\{-2G^{\un f\ov a\un g\ov c\ov d}+4G^{\un g\ov a\un f\ov c\ov d}\}-2F_{\un g}{}^{\ov a\ov b}F^{\un g}{}_{\un h\un i}G^{\un h\un f\un i}-4G_{\ov c\ov d}{}^{\ov a}{}_{\un g}\tilde G^{\ov c\ov d\un f\ov b\un g}-16G_{\ov c}{}^{\ov b}{}_{\un g}{}^{\ov a}{}_{\un h}G^{\ov c\un f\un g\un h}+4G^{\ov a}{}_{\un g\un h}G^{\ov b\un f\un g\un h}-2G^{\un f\ov b}{}_{\un g}{}^{\ov a}{}_{\un h}G^{\un g\un h}\big)+F^{\ov b}{}_{\un f\un g}\big(G_{\ov c}{}^{\un e}{}_{\ov d}{}^{\un f}\{16\tilde G^{\ov c\ov d\un g\ov a\un d}-8G^{\un g\ov c\ov d\ov a\un d}+16G^{\un d\ov a\un g\ov c\ov d}-8G^{\un g\ov a\un d\ov c\ov d}\}+G^{\un g}{}_{\un h}{}^{\un f}\{-4G^{\ov a\un d\un e\un h}+8G^{\ov a\un e\un d\un h}+4\tilde G^{\ov a\un h\un d\un e}\}+G^{\un d}{}_{\un h}{}^{\un f}\{-4G^{\ov a\un e\un g\un h}-4\tilde G^{\ov a\un h\un e\un g}\}-16\tilde G_{\ov c\ov d}{}^{\un g\ov a\un e}G^{\ov c\un d\ov d\un f}+8G^{\ov a\un d}{}_{\ov c}{}^{\un g}G^{\ov c\un e\un f}-8G^{\ov a\un e}{}_{\ov c}{}^{\un g}G^{\ov c\un d\un f}-G^{\ov a\un d\un f}G^{\un e\un g}%
+2G^{\ov a\un e\un f}G^{\un d\un g}+2G^{\ov a\un d\un g}{}_{\un h}G^{\un e\un h\un f}\big)+F_{\un f\un g\un h}\big(F^{\un g\ov a\ov b}\{G^{\un h}{}_{\un i}\big[-2D^{\un e}F^{\un d\un f\un i}+2D^{\un f}F^{\un d\un e\un i}\big]-2F^{\un d\un f}{}_{\un i}G^{\un e\un i\un h}\}+G_{\ov c}{}^{\ov b\un g\ov a\un h}\{-16G^{\ov c\un d\un e\un f}-16G^{\ov c\un f\un d\un e}\}+\tilde G^{\ov b\ov a\un g}{}_{\ov c}{}^{\un h}\{8G^{\ov c\un e\un d\un f}-8G^{\ov c\un f\un d\un e}\}+G^{\un f\ov a\un d}{}_{\ov c}{}^{\un h}\{-22G^{\ov b\un e\ov c\un g}+8G^{\ov b\un g\ov c\un e}\}+G^{\un f\un e\un h}\{-2G^{\ov a\un d\ov b\un g}+2G^{\ov a\un g\ov b\un d}\}+24G_{\ov c}{}^{\ov a\un g\ov b\un h}G^{\ov c\un d\un e\un f}+2G^{\ov a\un h\ov b\un g}G^{\un e\un d\un f}-2G^{\un f\ov a\un d\ov b\un h}G^{\un e\un g}\big)+G^{\ov b}{}_{\ov c\ov d\un f}\big(F^{\un e\ov c}{}_{\ov e}\{-16G^{\ov d\ov a\un f\ov e\un d}+28G^{\ov d\ov e\un f\ov a\un d}+12\tilde G^{\ov a\ov e\un d\ov d\un f}-28G^{\un d\ov a\ov e\ov d\un f}-20G^{\un d\ov d\un f\ov a\ov e}+12G^{\un f\ov d\un d\ov a\ov e}\}+F^{\un d\ov a}{}_{\ov e}\{12\tilde G^{\ov e\ov c\un e\ov d\un f}-8G^{\un e\ov e\ov c\ov d\un f}-8G^{\un e\ov d\un f\ov e\ov c}+12G^{\un f\ov d\un e\ov e\ov c}\}+F^{\un d\ov c}{}_{\ov e}\{-4G^{\un e\ov a\ov e\ov d\un f}-4G^{\un e\ov d\un f\ov a\ov e}+24G^{\un f\ov d\un e\ov a\ov e}\}\big)+G^{\ov a\ov b}{}_{\ov c\un f}\big(F^{\un d}{}_{\ov d\ov e}\{2\tilde G^{\ov d\ov e\un e\ov c\un f}-2G^{\un e\ov d\ov e\ov c\un f}-2G^{\un e\ov c\un f\ov d\ov e}\}+D_{\un g}F^{\un f\ov c}{}_{\ov d}\{-12G^{\ov d\un g\un d\un e}-2\tilde G^{\ov d\un g\un d\un e}\}+G_{\ov d\un g}{}^{\un d\un f}\{8D^{\ov d}F^{\ov c\un e\un g}+16D^{\un g}F^{\un e\ov c\ov d}\}-8D^{\ov c}F^{\un d}{}_{\ov d\ov e}G^{\ov d\un f\ov e\un e}+4D^{\ov c}F^{\un f}{}_{\ov d\ov e}G^{\ov d\un d\ov e\un e}%
+2D^{\un f}F_{\un g}{}^{\ov c}{}_{\ov d}\tilde G^{\ov d\un g\un d\un e}+2D_{\un g}F^{\un d\un e}{}_{\un h}G^{\ov c\un g\un f\un h}-8D_{\ov d}F^{\ov c\un d}{}_{\un g}G^{\ov d\un e\un f\un g}\big)+F_{\un f}{}^{\ov a\ov b}\big(G_{\ov c\ov d\ov e}{}^{\un d}\{-4G^{\un f\ov c\ov d\ov e\un e}+2G^{\un e\ov e\un f\ov c\ov d}\}+G_{\ov c}{}^{\un d}{}_{\ov d\un g}\{-8G^{\un e\ov c\ov d\un g\un f}-8G^{\un g\ov d\un f\ov c\un e}\}+G^{\un f}{}_{\un g}\{\tfrac{1}{4}G^{\un e\un d\un g}+\tfrac{1}{4}G^{\un e\un g\un d}\}+4G_{\ov c}{}^{\un d}{}_{\un g}\tilde G^{\ov c\un e\un f\un g}-4G_{\ov c\un g}{}^{\un d}G^{\ov c\un e\un f\un g}-2G_{\ov c\un g}{}^{\un f}G^{\ov c\un g\un d\un e}\big)+F_{\un f}{}^{\ov a}{}_{\ov c}\big(G^{\ov b\un e}{}_{\ov d\un g}\{8G^{\un d\ov c\ov d\un g\un f}-8G^{\un d\ov c\un f\ov d\un g}\}+G_{\ov d\un g}{}^{\un d\un e}\{24G^{\ov d\ov b\un f\ov c\un g}+12G^{\ov d\ov c\un g\ov b\un f}\}-24G_{\ov d}{}^{\ov c\un f\ov b}{}_{\un g}G^{\ov d\un d\un e\un g}-2G^{\ov b}{}_{\un g}{}^{\ov c\un e}G^{\un g\un f\un d}-16G^{\ov b}{}_{\un g\ov d}{}^{\un e}G^{\un d\ov c\ov d\un g\un f}\big)+G_{\ov c\un f}{}^{\un d}{}_{\un g}\big(24F^{\un e\ov a}{}_{\ov d}G^{\ov c\ov d\un f\ov b\un g}-4D^{\ov c}F^{\un f\ov a\ov b}G^{\un e\un g}-12D^{\ov c}F^{\un f\ov a}{}_{\ov d}G^{\ov b\un e\ov d\un g}+4D^{\un f}F_{\un h}{}^{\ov a\ov b}\tilde G^{\ov c\un g\un e\un h}-4D^{\un g}F_{\un h}{}^{\ov a\ov b}\tilde G^{\ov c\un f\un e\un h}+2D_{\un h}F^{\un e\ov a\ov b}G^{\ov c\un f\un g\un h}\big)+F^{\ov b\un e}{}_{\un f}\big(G_{\ov c\un g}{}^{\un f}\{6G^{\ov a\un d\ov c\un g}-8G^{\ov a\un g\ov c\un d}\}+G^{\ov a}{}_{\un g}{}^{\un f}G^{\un d\un g}-4G^{\ov a}{}_{\un g}{}^{\un d}{}_{\un h}G^{\un g\un h\un f}\big)+F^{\un d\ov b}{}_{\ov c}\big(G_{\ov d}{}^{\ov c}{}_{\un f}{}^{\ov a}{}_{\un g}\{16\tilde G^{\ov d\un e\un f\un g}%
+8\tilde G^{\ov d\un g\un e\un f}\}-2G^{\ov a\ov c}{}_{\ov d\un f}G^{\ov d\un f\un e}+6G_{\un f}{}^{\ov c\un e\ov a}{}_{\un g}G^{\un f\un g}\big)+D_{\ov c}F_{\un f}{}^{\ov b}{}_{\ov d}\big(G^{\ov c\un d\un e}{}_{\un g}\{-24G^{\ov a\un f\ov d\un g}+24G^{\ov a\un g\ov d\un f}\}-4G^{\ov d}{}_{\ov e}{}^{\ov c\un e}G^{\ov a\un d\ov e\un f}-12G^{\ov a\un d\ov d}{}_{\un g}\tilde G^{\ov c\un e\un f\un g}\big)+F^{\ov b\un d}{}_{\un f}\big(8G^{\ov a}{}_{\un g\ov c}{}^{\un e}G^{\ov c\un g\un f}-2G^{\ov a}{}_{\un g}{}^{\un f}G^{\un e\un g}+8G^{\ov a}{}_{\un g}{}^{\un e}{}_{\un h}G^{\un g\un h\un f}\big)+G^{\ov a}{}_{\un f}{}^{\ov b}{}_{\un g}\big(D_{\ov c}F^{\un f\un g}{}_{\un h}\{8G^{\ov c\un d\un e\un h}+4G^{\ov c\un h\un d\un e}\}+2F^{\un d}{}_{\ov c\ov d}G^{\un e\ov c\ov d\un g\un f}\big)+G_{\un f\un g}\big(\tfrac{9}{2}F^{\un d\ov a}{}_{\ov c}G^{\un f\ov b\un e\ov c\un g}-6F^{\un e\ov b}{}_{\ov c}G^{\un d\ov a\un f\ov c\un g}-2D_{\ov c}F^{\un g\ov a\ov b}G^{\ov c\un f\un d\un e}\big)+F^{\un d}{}_{\un f\un g}\big(-12G_{\ov c\ov d}{}^{\ov b\un e}G^{\ov a\ov c\un f\ov d\un g}+8G_{\ov c}{}^{\ov a\un e\ov b}{}_{\un h}G^{\ov c\un g\un f\un h}\big)+D^{\ov a}F_{\un f\ov c\ov d}\big(-20G^{\ov c}{}_{\ov e}{}^{\ov b\un d}G^{\ov d\un f\ov e\un e}+10G^{\ov c}{}_{\ov e}{}^{\ov b\un e}G^{\ov d\un f\ov e\un d}\big)+D^{\ov b}F_{\un f\ov c\ov d}\big(8G^{\ov c\ov d}{}_{\ov e}{}^{\un d}G^{\ov a\un e\ov e\un f}+16G^{\ov c\un e\ov d}{}_{\un g}G^{\ov a\un d\un f\un g}\big)+D^{\un d}F_{\un f\un g\un h}G^{\ov a\un g}{}_{\ov c}{}^{\un h}\{-8G^{\ov b\un e\ov c\un f}+16G^{\ov b\un f\ov c\un e}\}+G_{\ov c\ov d}{}^{\ov b}{}_{\un f}\big(-8F^{\ov a\un d}{}_{\un g}G^{\un f\ov d\un e\ov c\un g}-2F^{\un d\ov a}{}_{\ov e}G^{\un e\ov e\un f\ov c\ov d}\big)+16F^{\un e}{}_{\ov c\ov d}G^{\ov a}{}_{\ov e}{}^{\ov d\ov b}{}_{\un f}G^{\ov c\un f\ov e\un d}%
-4D_{\un f}F^{\un e\ov b}{}_{\ov c}G_{\ov d\ov e}{}^{\ov a\un f}G^{\ov d\ov e\ov c\un d}-4D_{\ov c}F_{\un f\ov d\ov e}G^{\ov a\ov d\ov c\un e}G^{\ov b\un d\ov e\un f}\big]$\allowbreak\ 
$+G_{\ov a\un d\un e\un f}\big[F_{\un g\ov b\ov c}\big(G^{\un e\un g}\{4G^{\ov a\ov c\un f\ov b\un d}-\tilde G^{\ov b\ov c\un f\ov a\un d}+G^{\un f\ov b\ov c\ov a\un d}-G^{\un d\ov a\un f\ov b\ov c}+G^{\un f\ov a\un d\ov b\ov c}\}+G^{\un d\ov c\un e\ov b}{}_{\un h}\{-8G^{\ov a\un f\un g\un h}-16G^{\ov a\un h\un f\un g}-2\tilde G^{\ov a\un f\un g\un h}\}+G^{\un f\ov c}{}_{\un h}{}^{\ov b\un e}\{8G^{\ov a\un d\un g\un h}+16G^{\ov a\un h\un d\un g}+8\tilde G^{\ov a\un g\un d\un h}\}+G_{\ov d}{}^{\un e\un f\un g}\{-4G^{\ov a\ov b\ov c\ov d\un d}-4G^{\ov d\ov b\ov c\ov a\un d}\}+G^{\un g\ov b\un e\ov c}{}_{\un h}\{-12G^{\ov a\un d\un f\un h}+24G^{\ov a\un f\un d\un h}\}+2F^{\ov b\un f\un g}D^{\ov c}F^{\ov a\un d}{}_{\un h}G^{\un e\un h}+4G_{\ov d}{}^{\ov b\ov c\ov a\un f}G^{\ov d\un e\un d\un g}+G^{\ov b\ov c\ov a\un d}G^{\un f\un g\un e}+G^{\ov b\ov c\ov a\un f}G^{\un d\un e\un g}-12G^{\ov b}{}_{\ov d}{}^{\ov a\un f}G^{\un d\ov c\un e\ov d\un g}+16G^{\ov b}{}_{\ov d}{}^{\ov a\un g}G^{\un f\ov c\un d\ov d\un e}-2G^{\ov a\ov b\un g\ov c\un e}G^{\un d\un f}+8\tilde G^{\ov a}{}_{\un h}{}^{\un d\un f}G^{\un g\ov b\un h\ov c\un e}\big)+G^{\un e}{}_{\un g}\big(F_{\ov b}{}^{\un g}{}_{\un h}\{-4G^{\un d\ov a\ov b\un f\un h}-8G^{\un d\ov a\un h\ov b\un f}-4G^{\un d\ov b\un h\ov a\un f}+2G^{\un f\ov b\un h\ov a\un d}-4G^{\un h\ov b\un f\ov a\un d}\}+F^{\ov a\un g}{}_{\un h}\{2F_{\ov b}{}^{\un h}{}_{\un i}D^{\un d}F^{\ov b\un f\un i}+G^{\un d\un h\un f}\}+F^{\un d}{}_{\ov b\ov c}\{-G^{\un f\ov a\un g\ov b\ov c}-8G^{\un f\ov b\un g\ov c\ov a}\}+F_{\ov b}{}^{\un f}{}_{\un h}\{2F^{\un d\ov a}{}_{\ov c}D^{\ov b}F^{\ov c\un g\un h}+4F_{\ov c}{}^{\un d\un g}D^{\ov b}F^{\un h\ov a\ov c}\}+F^{\ov a\un d}{}_{\un h}G^{\un g\un f\un h}+2F^{\un d\un g}{}_{\un h}G^{\ov a\un f\un h}-F^{\un f\un g}{}_{\un h}G^{\ov a\un d\un h}%
+F^{\un f}{}_{\ov b\ov c}G^{\un d\ov a\un g\ov b\ov c}+6D^{\un d}F_{\un h}{}^{\ov a}{}_{\ov b}G^{\ov b\un h\un f\un g}-2D_{\un h}F^{\un d\ov a}{}_{\ov b}\tilde G^{\ov b\un g\un f\un h}\big)+F^{\un e}{}_{\ov b\ov c}\big(F_{\ov d}{}^{\un f}{}_{\un g}\{F^{\ov a\un d}{}_{\un h}\big[-4G^{\ov d\ov b\un g\ov c\un h}+2\tilde G^{\ov b\ov c\un h\ov d\un g}\big]-2F^{\ov d\un g}{}_{\un h}G^{\un d\ov a\un h\ov b\ov c}-2F^{\un d\ov a}{}_{\ov e}G^{\ov e\ov b\ov c\ov d\un g}\}+G^{\un f}{}_{\un g}\{4G^{\ov a\ov c\un g\ov b\un d}-\tilde G^{\ov b\ov c\un g\ov a\un d}+\tfrac{1}{2}G^{\un g\ov b\ov c\ov a\un d}+\tfrac{1}{2}G^{\un g\ov a\un d\ov b\ov c}\}+G^{\un d}{}_{\un g}\{4G^{\ov a\ov c\un f\ov b\un g}-\tfrac{1}{2}G^{\un g\ov a\un f\ov b\ov c}\}-4G^{\ov b\ov c}{}_{\ov d\un g}G^{\un g\ov a\un d\ov d\un f}-8\tilde G^{\ov a}{}_{\un g}{}^{\un f}{}_{\un h}G^{\un d\ov c\un g\ov b\un h}\big)+G_{\ov b\ov c\ov d}{}^{\un e}\big(F^{\ov a\un d}{}_{\un g}\{-2G^{\un f\ov b\ov c\ov d\un g}-2G^{\un f\ov d\un g\ov b\ov c}\}+F^{\ov d\un f}{}_{\un g}\{-4G^{\ov a\ov b\un d\ov c\un g}+2\tilde G^{\ov b\ov c\un g\ov a\un d}\}+F^{\un f\ov b}{}_{\ov e}\{-8G^{\ov a\ov e\ov c\ov d\un d}-8G^{\ov d\ov e\ov c\ov a\un d}\}+G^{\ov b\ov c\ov d}{}_{\un g}\{2D^{\un d}F^{\ov a\un f\un g}-2D^{\un f}F^{\ov a\un d\un g}\}-8F^{\ov d\un d}{}_{\un g}G^{\ov a\ov c\un f\ov b\un g}+2D^{\ov a}F^{\un d\ov d}{}_{\ov e}G^{\ov b\ov c\ov e\un f}-4D^{\ov a}F^{\un f\ov d}{}_{\ov e}G^{\ov b\ov c\ov e\un d}+8D^{\ov d}F^{\un d\ov c}{}_{\ov e}G^{\ov b\ov e\ov a\un f}\big)+F^{\ov a\un f}{}_{\un g}\big(G_{\ov b\ov c\ov d}{}^{\un g}\{8G^{\ov d\ov c\un e\ov b\un d}-2G^{\un d\ov b\ov c\ov d\un e}-2G^{\un d\ov d\un e\ov b\ov c}\}+G^{\un g}{}_{\un h}\{-G^{\un d\un h\un e}+2G^{\un h\un d\un e}\}-8G_{\ov b\ov c\ov d}{}^{\un d}G^{\ov d\ov c\un e\ov b\un g}%
-4G_{\ov b}{}^{\un d}{}_{\un h}G^{\ov b\un e\un g\un h}+4G_{\ov b}{}^{\un e}{}_{\un h}G^{\ov b\un d\un g\un h}+\tfrac{1}{2}G^{\un d}{}_{\un h}G^{\un h\un e\un g}\big)+G_{\un g\un h}\big(D^{\ov a}F_{\ov b}{}^{\un f\un g}\{-4G^{\ov b\un d\un e\un h}+4G^{\ov b\un e\un d\un h}\}-F^{\ov a\un d\un h}G^{\un g\un f\un e}+2F^{\un d\ov a}{}_{\ov b}F_{\ov c}{}^{\un e\un h}D^{\ov b}F^{\ov c\un f\un g}-4D^{\ov a}F_{\ov b}{}^{\un d\un h}G^{\ov b\un e\un f\un g}\big)+F_{\ov b}{}^{\un f}{}_{\un g}\big(-2F^{\ov a}{}_{\un h\un i}F^{\ov b\un g\un i}G^{\un d\un e\un h}-4G^{\ov b}{}_{\ov c}{}^{\ov a\un d}G^{\ov c\un e\un g}+8G_{\ov c\ov d}{}^{\ov a\un g}G^{\ov b\ov d\un e\ov c\un d}+2G^{\ov b\un e}{}_{\un h}G^{\ov a\un d\un g\un h}\big)+F^{\ov a\un d}{}_{\un g}\big(12G_{\ov b\ov c\ov d}{}^{\un f}G^{\ov d\ov c\un e\ov b\un g}-8G_{\ov b\ov c\ov d}{}^{\un g}G^{\ov d\ov c\un e\ov b\un f}+4G_{\ov b}{}^{\un f}{}_{\un h}G^{\ov b\un e\un g\un h}\big)+F_{\un g}{}^{\ov a}{}_{\ov b}\big(8G_{\ov c\ov d}{}^{\ov b\un g}G^{\un d\ov d\un e\ov c\un f}-6G^{\ov b\un g\un f}{}_{\un h}G^{\un d\un e\un h}\big)+G^{\ov a}{}_{\un g\un h}\big(-4F_{\ov b}{}^{\un d\un h}G^{\ov b\un e\un f\un g}+4F_{\ov b}{}^{\un e\un h}G^{\ov b\un d\un f\un g}\big)-2F^{\un d}{}_{\un g\un h}G^{\ov a\un h\un f}{}_{\un i}G^{\un g\un e\un i}-F^{\un d}{}_{\ov b\ov c}G^{\ov b\ov c\ov a}{}_{\un g}G^{\un f\un g\un e}-2F_{\ov b\un g\un h}G^{\ov b\un e\un g}G^{\ov a\un d\un f\un h}\big]$\allowbreak\ 
$+G_{\ov a\ov b\ov c\un d}\big[F_{\un e\ov d\ov e}\big(G^{\ov a\ov b\ov d}{}_{\un f}\{-4G^{\un d\ov c\ov e\un f\un e}-8G^{\un d\ov c\un e\ov e\un f}-4G^{\un e\ov e\un f\ov c\un d}+2G^{\un f\ov e\un e\ov c\un d}\}+F^{\ov c\un d}{}_{\un f}\{4F^{\ov a\un f}{}_{\un g}G^{\ov b\ov d\un e\ov e\un g}+2F_{\un g}{}^{\ov a\ov b}G^{\un e\ov d\un g\ov e\un f}-4D_{\ov f}F^{\un e\ov b\ov e}G^{\ov a\ov d\ov f\un f}\}+G^{\ov d}{}_{\ov f}{}^{\ov b\un e}\{4G^{\ov a\ov e\ov f\ov c\un d}-4G^{\ov c\ov f\ov e\ov a\un d}\}-F^{\un e\ov a\ov b}D^{\un d}F_{\un f}{}^{\ov c}{}_{\ov f}G^{\ov d\ov e\ov f\un f}+8G^{\ov a}{}_{\ov f}{}^{\ov e\ov b\un e}G^{\ov d\ov f\ov c\un d}+2G^{\ov b\ov d\ov e}{}_{\ov f}{}^{\un e}G^{\ov a\ov f\ov c\un d}+G^{\ov c\ov d\ov e}{}_{\ov f}{}^{\un e}G^{\ov a\ov b\ov f\un d}+G^{\ov a\ov b\ov c}{}_{\un f}G^{\un d\ov e\un e\ov d\un f}-2G^{\ov d\ov e\ov c}{}_{\un f}G^{\un e\ov b\un f\ov a\un d}\big)+F_{\ov d\un e\un f}\big(G^{\ov a\ov b}{}_{\ov e}{}^{\un e}\{2G^{\ov d\ov e\un f\ov c\un d}+2\tilde G^{\ov c\ov e\un d\ov d\un f}-2G^{\un d\ov c\ov e\ov d\un f}-2G^{\un d\ov d\un f\ov c\ov e}+4G^{\un f\ov d\un d\ov c\ov e}\}+G^{\ov b}{}_{\ov e}{}^{\ov c\un e}\{4G^{\un d\ov a\ov e\ov d\un f}+4G^{\un d\ov d\un f\ov a\ov e}-8G^{\un f\ov d\un d\ov a\ov e}\}+G^{\ov b}{}_{\ov e}{}^{\ov d\un f}\{-8G^{\ov c\ov a\un d\ov e\un e}+8\tilde G^{\ov a\ov e\un e\ov c\un d}\}-8F^{\ov c\un d\un f}F_{\un g}{}^{\ov a}{}_{\ov e}G^{\ov d\ov b\un g\ov e\un e}-2F_{\ov e}{}^{\un d}{}_{\un g}D^{\un g}F^{\un f\ov d\ov e}G^{\ov a\ov b\ov c\un e}+G^{\ov a\ov b\ov d\un f}G^{\ov c\un d\un e}+2G^{\ov a\ov b}{}_{\ov e}{}^{\un d}G^{\ov d\ov c\un f\ov e\un e}\big)+G_{\ov d\ov e}{}^{\ov b}{}_{\un e}\big(F^{\ov a\un e}{}_{\un f}\{4G^{\ov c\ov d\un d\ov e\un f}-2\tilde G^{\ov d\ov e\un f\ov c\un d}\}+F^{\ov c\un d}{}_{\un f}\{2G^{\un e\ov d\ov e\ov a\un f}%
+2G^{\un e\ov a\un f\ov d\ov e}\}+G^{\ov d\ov e\ov a}{}_{\un f}\{-2D^{\un d}F^{\ov c\un e\un f}+2D^{\un e}F^{\ov c\un d\un f}\}\big)+G^{\ov b}{}_{\ov d}{}^{\ov c}{}_{\un e}\big(G^{\ov a\ov d}{}_{\ov e\un f}\{4D^{\un e}F^{\ov e\un d\un f}-4D^{\un f}F^{\ov e\un d\un e}\}-2F_{\un f}{}^{\ov a\ov d}G^{\un e\un f\un d}-4D_{\un f}F^{\un e\ov a\ov d}G^{\un d\un f}\big)+F^{\ov c\un d}{}_{\un e}G^{\ov b}{}_{\ov d\ov e\un f}\{-8G^{\ov e\ov a\un f\ov d\un e}+4G^{\un f\ov a\ov d\ov e\un e}+4G^{\un f\ov e\un e\ov a\ov d}\}+G^{\ov a\ov b}{}_{\ov d\un e}\big(2F^{\ov d\un d}{}_{\un f}G^{\ov c\un e\un f}-D^{\un d}F_{\un f}{}^{\ov c\ov d}G^{\un e\un f}-\tfrac{1}{2}D_{\un f}F^{\un e\ov c\ov d}G^{\un d\un f}\big)+F^{\un d}{}_{\ov d\ov e}G^{\ov c\ov d}{}_{\ov f\un e}\{-4F_{\un f}{}^{\ov a\ov b}D^{\ov f}F^{\ov e\un e\un f}-4G^{\ov f\ov a\ov b\ov e\un e}\}+2F^{\ov b}{}_{\un e\un f}F^{\un d\ov c}{}_{\ov d}D^{\ov d}F^{\ov a\un f}{}_{\un g}G^{\un e\un g}+2F_{\un e}{}^{\ov a\ov b}\tilde G_{\ov d}{}^{\un e}{}_{\un f\un g}G^{\un f\ov c\un d\ov d\un g}-8F_{\un e}{}^{\ov b}{}_{\ov d}\tilde G^{\ov c}{}_{\un f}{}^{\un d}{}_{\un g}G^{\un e\ov d\un f\ov a\un g}+4F_{\un e\un f\un g}G^{\ov c\ov b\un e\ov a\un g}G^{\un d\un f}-4D_{\ov d}F_{\un e}{}^{\ov c}{}_{\ov e}G^{\ov a}{}_{\ov f}{}^{\ov d\un e}G^{\ov b\ov f\ov e\un d}\big]$\allowbreak\ 
$+G_{\un d\un e}\big[F_{\un f\ov a\ov b}\big(F_{\ov c}{}^{\un e}{}_{\un g}\{F^{\un d\un f}{}_{\un h}\big[\tilde G^{\ov a\ov b\un h\ov c\un g}-G^{\un h\ov a\ov b\ov c\un g}+G^{\un g\ov c\un h\ov a\ov b}-G^{\un h\ov c\un g\ov a\ov b}\big]+4F^{\un f\ov b}{}_{\ov d}G^{\un g\ov a\un d\ov d\ov c}+4F^{\un g\ov c}{}_{\ov d}G^{\un f\ov a\un d\ov b\ov d}\}+G^{\un e}{}_{\un g}\{-\tfrac{3}{8}G^{\un d\ov b\un f\ov a\un g}-G^{\un f\ov a\un d\ov b\un g}\}-2F^{\un d}{}_{\un g\un h}F^{\un e\un g}{}_{\un i}G^{\un f\ov a\un h\ov b\un i}+2G_{\ov c}{}^{\ov a\un f\ov b}{}_{\un g}\tilde G^{\ov c\un d\un e\un g}-\tfrac{1}{2}G^{\un d\ov b}{}_{\un g}{}^{\ov a\un e}G^{\un f\un g}\big)+F_{\ov a}{}^{\un e}{}_{\un f}\big(\tilde G^{\ov a}{}_{\un g}{}^{\un d}{}_{\un h}\{-G^{\un f\un g\un h}+G^{\un f\un h\un g}\}-F^{\ov a}{}_{\un g\un h}D^{\un f}F^{\un d\un h}{}_{\un i}G^{\un g\un i}\big)-F_{\ov a\un f\un g}\tilde G^{\ov a\un e\un d}{}_{\un h}G^{\un g\un h\un f}\big]$
\end{flushleft}

\medskip\noindent\textit{Terms with 8 fluxes and 0 derivatives (184 terms).}\nopagebreak
\begin{flushleft}\scriptsize
$G_{\ov a\un d\ov b\un e}\big[G_{\ov c\un f\ov d\un g}\big(F^{\un f\ov c}{}_{\ov e}\{F^{\un e\ov b\ov d}\big[-14G^{\ov a\un d\ov e\un g}+20G^{\ov a\un g\ov e\un d}\big]+12F^{\ov b\un d\un g}G^{\ov d\ov e\ov a\un e}-8F^{\ov b\un e\un g}G^{\ov d\ov e\ov a\un d}+16F^{\un d\ov b\ov d}G^{\ov a\un e\ov e\un g}\}+F^{\un f\un g}{}_{\un h}\{F^{\un e\ov b\ov d}\big[-20G^{\ov a\un d\ov c\un h}+32G^{\ov a\un h\ov c\un d}\big]+24F^{\un d\ov b\ov d}G^{\ov a\un e\ov c\un h}-12F^{\un h\ov b\ov d}G^{\ov a\un d\ov c\un e}\}+F_{\un h}{}^{\ov c\ov d}\{F^{\ov a\un d\un g}\big[16G^{\ov b\un f\un e\un h}+8\tilde G^{\ov b\un h\un e\un f}\big]-16F^{\ov a\un e\un g}G^{\ov b\un f\un d\un h}+2F^{\un d\un h}{}_{\un i}F^{\un e\un f\un g}F^{\un i\ov a\ov b}\}+F^{\un f\ov d}{}_{\ov e}\{-12F^{\ov b\un d\un g}G^{\ov c\ov e\ov a\un e}+8F^{\ov b\un e\un g}G^{\ov c\ov e\ov a\un d}+4F^{\un g\ov a\ov b}G^{\ov c\un e\ov e\un d}\}+F^{\un d\ov b\ov d}\{12F^{\un e\un f}{}_{\un h}G^{\ov a\un g\ov c\un h}+8F^{\un e\un g}{}_{\un h}G^{\ov a\un f\ov c\un h}\}+G^{\ov c\ov d\ov b\un d}\{-16G^{\ov a\un e\un f\un g}-8\tilde G^{\ov a\un f\un e\un g}\}+G^{\ov a\un d\ov c}{}_{\un h}\{12F^{\un e\un f\un h}F^{\un g\ov b\ov d}-8F^{\un e\un g\un h}F^{\un f\ov b\ov d}\}+G^{\ov a\un e\ov c\un f}\{-28G^{\ov b\un d\ov d\un g}+24G^{\ov b\un g\ov d\un d}\}+4F^{\un e\ov d}{}_{\ov e}F^{\un g\ov a\ov b}G^{\ov c\un f\ov e\un d}+2G^{\ov c\ov d\ov a\un d}\tilde G^{\ov b\un e\un f\un g}-4G^{\ov c\ov d\ov a\un e}\tilde G^{\ov b\un d\un f\un g}+12G^{\ov c\ov d\ov b\un e}G^{\ov a\un d\un f\un g}-8G^{\ov c\ov d\ov b\un g}G^{\ov a\un d\un e\un f}-6G^{\ov a\un d\ov b\un f}G^{\ov c\un g\ov d\un e}+3G^{\ov a\un d\ov b\un g}G^{\ov c\un f\ov d\un e}+4G^{\ov a\un d\ov c\un e}G^{\ov b\un f\ov d\un g}+6G^{\ov a\un d\ov c\un f}G^{\ov b\un e\ov d\un g}+3G^{\ov a\un e\ov b\un f}G^{\ov c\un g\ov d\un d}%
+16G^{\ov a\un e\ov c\un g}G^{\ov b\un d\ov d\un f}\big)+F_{\ov c}{}^{\un e}{}_{\un f}\big(F^{\ov c\un f}{}_{\un g}\{G^{\ov b\un g}{}_{\ov d\un h}\big[10G^{\ov a\un d\ov d\un h}-12G^{\ov a\un h\ov d\un d}\big]-2F^{\un d}{}_{\un h\un i}F^{\un i\ov a\ov b}G^{\un g\un h}-4F_{\un h}{}^{\ov b}{}_{\ov d}F^{\un h\ov d}{}_{\ov e}G^{\ov a\un d\ov e\un g}+4G^{\ov a\ov b}{}_{\ov d\un h}G^{\ov d\un h\un d\un g}-2G_{\ov d\ov e}{}^{\ov a\un d}G^{\ov d\ov e\ov b\un g}+4G_{\ov d\ov e}{}^{\ov a\un g}G^{\ov d\ov e\ov b\un d}+G^{\ov a}{}_{\un h}{}^{\ov b\un g}G^{\un d\un h}+8G^{\ov a}{}_{\un h\ov d}{}^{\un g}G^{\ov b\un d\ov d\un h}\}+F_{\ov d}{}^{\un f}{}_{\un g}\{F^{\ov d\un g}{}_{\un h}\big[2F^{\ov c\un h}{}_{\un i}G^{\ov a\un d\ov b\un i}-2F^{\un d\ov b}{}_{\ov e}G^{\ov a\ov e\ov c\un h}\big]+G^{\ov a\ov b\ov c}{}_{\un h}\big[-4G^{\ov d\un d\un g\un h}+8G^{\ov d\un g\un d\un h}\big]+4G^{\ov a\ov b}{}_{\ov e}{}^{\un d}G^{\ov c\ov e\ov d\un g}\}+F_{\un g}{}^{\ov b}{}_{\ov d}\{-G^{\ov a\ov d\ov c\un f}G^{\un d\un g}+12G^{\ov a}{}_{\ov e}{}^{\ov c\un f}G^{\ov d\un d\ov e\un g}+28G^{\ov d}{}_{\ov e}{}^{\ov c\un f}G^{\ov a\un d\ov e\un g}+4G^{\ov a\un d\ov d}{}_{\un h}\tilde G^{\ov c\un f\un g\un h}\}+F^{\un d}{}_{\un g\un h}\{-8G^{\ov a}{}_{\ov d}{}^{\ov c\un f}G^{\ov b\un h\ov d\un g}+8G^{\ov b}{}_{\ov d}{}^{\ov c\un f}G^{\ov a\un h\ov d\un g}\}+F_{\un g\un h\un i}G^{\ov a\un i\ov b\un h}\big[16G^{\ov c\un f\un d\un g}-8G^{\ov c\un g\un d\un f}\big]+F_{\un g\ov d\ov e}G^{\ov d\ov e\ov c\un f}\big[2G^{\ov a\un d\ov b\un g}-2G^{\ov a\un g\ov b\un d}\big]+4F^{\un d\ov b}{}_{\ov d}G^{\ov a}{}_{\un g}{}^{\ov d}{}_{\un h}\tilde G^{\ov c\un f\un g\un h}+6F_{\un g}{}^{\ov a}{}_{\ov d}G^{\ov b}{}_{\ov e}{}^{\ov c\un f}G^{\ov d\un g\ov e\un d}\big)+G_{\un f\un g}\big(F^{\un e\un f}{}_{\un h}\{F^{\un g\un h}{}_{\un i}\big[G^{\ov a\un d\ov b\un i}%
-G^{\ov a\un i\ov b\un d}\big]-4F^{\un d\ov b}{}_{\ov c}G^{\ov a\un h\ov c\un g}+2F^{\un g\ov b}{}_{\ov c}G^{\ov a\un d\ov c\un h}-4F^{\un h\ov b}{}_{\ov c}G^{\ov a\un d\ov c\un g}\}+G^{\ov a\un d\un f}{}_{\un h}\{-3G^{\ov b\un e\un g\un h}-8G^{\ov b\un h\un e\un g}-4\tilde G^{\ov b\un g\un e\un h}\}+G^{\ov a\ov b}{}_{\ov c}{}^{\un g}\{-2G^{\ov c\un e\un d\un f}+4\tilde G^{\ov c\un d\un e\un f}\}+G^{\ov a}{}_{\un h}{}^{\un f}{}_{\un i}\{-4F^{\ov b\un d\un g}F^{\un e\un h\un i}+2F^{\ov b\un g\un i}F^{\un d\un e\un h}\}+G^{\ov b\un d\un g}{}_{\un h}\{4G^{\ov a\un e\un f\un h}+2\tilde G^{\ov a\un f\un e\un h}\}+4F_{\un h}{}^{\ov b}{}_{\ov c}F^{\ov c\un g\un h}G^{\ov a\un d\un e\un f}-2G^{\ov a\ov b}{}_{\ov c}{}^{\un d}\tilde G^{\ov c\un f\un e\un g}+2G^{\ov a\ov b}{}_{\ov c}{}^{\un f}G^{\ov c\un g\un d\un e}+\tfrac{1}{2}G^{\ov a\un d\ov b\un f}G^{\un e\un g}+2G^{\ov a\un d}{}_{\ov c}{}^{\un e}G^{\ov b\un g\ov c\un f}-8G^{\ov a\un d}{}_{\ov c}{}^{\un f}G^{\ov b\un g\ov c\un e}-\tfrac{1}{2}G^{\ov a\un e\ov b\un f}G^{\un d\un g}+4G^{\ov a\un e}{}_{\ov c}{}^{\un f}G^{\ov b\un g\ov c\un d}\big)+G^{\ov a}{}_{\un f\ov c\un g}\big(F^{\un f\un g}{}_{\un h}\{F^{\un e\un h}{}_{\un i}\big[8G^{\ov b\un d\ov c\un i}+4G^{\ov b\un i\ov c\un d}\big]+2F^{\un d\ov b\ov c}G^{\un e\un h}-24F^{\un d\ov b}{}_{\ov d}G^{\ov c\un e\ov d\un h}\}+F^{\un e\un f\un g}\{8F^{\un d}{}_{\un h\un i}G^{\ov b\un i\ov c\un h}+2F_{\un h}{}^{\ov b\ov c}G^{\un d\un h}\}+F^{\un g\ov b\ov c}F_{\ov d}{}^{\un f}{}_{\un h}\big[-24G^{\ov d\un e\un d\un h}+24G^{\ov d\un h\un d\un e}\big]-8F^{\un d\ov b\ov c}F_{\ov d}{}^{\un g}{}_{\un h}\tilde G^{\ov d\un e\un f\un h}-8F^{\un d\un f\un g}F^{\un e}{}_{\un h\un i}G^{\ov b\un i\ov c\un h}-2F^{\un e\un g}{}_{\un h}F^{\un h\ov b\ov c}G^{\un d\un f}-8G^{\ov b\un d}{}_{\ov d}{}^{\un f}G^{\ov c\un e\ov d\un g}%
-16G^{\ov b\un d}{}_{\ov d}{}^{\un g}G^{\ov c\un f\ov d\un e}\big)+G_{\ov c\un f\un g\un h}\big(F^{\un g\ov a\ov b}\{F^{\un f\un h}{}_{\un i}\big[8G^{\ov c\un e\un d\un i}-8G^{\ov c\un i\un d\un e}\big]+4F^{\un d\un f}{}_{\un i}G^{\ov c\un i\un e\un h}+4F^{\un e\un h}{}_{\un i}G^{\ov c\un f\un d\un i}\}+G^{\ov a\un g\ov b\un f}\{8G^{\ov c\un d\un e\un h}-8G^{\ov c\un e\un d\un h}+16G^{\ov c\un h\un d\un e}\}+G^{\ov c\un f\un d\un h}\{-2F^{\un e\un g}{}_{\un i}F^{\un i\ov a\ov b}+6G^{\ov a\un e\ov b\un g}-6G^{\ov a\un g\ov b\un e}\}+\tilde G^{\ov c\un e\un f\un h}\{-4G^{\ov a\un d\ov b\un g}+4G^{\ov a\un g\ov b\un d}\}-4G^{\ov a\un g\ov b\un h}G^{\ov c\un f\un d\un e}\big)+G_{\ov c\ov d\ov e\un f}\big(F_{\un g}{}^{\ov a\ov b}F^{\un g\ov c\ov d}\big[-4G^{\ov e\un e\un d\un f}+2G^{\ov e\un f\un d\un e}\big]+G^{\ov c\ov d\ov b\un e}\{-3G^{\ov a\un d\ov e\un f}+8G^{\ov a\un f\ov e\un d}\}+G^{\ov c\ov d\ov e}{}_{\un g}\{F^{\ov a\un d\un f}F^{\ov b\un e\un g}-2F^{\ov a\un e\un f}F^{\ov b\un d\un g}\}-2G^{\ov a\ov b\ov e\un d}G^{\ov c\un f\ov d\un e}-4G^{\ov c\ov d\ov b\un d}G^{\ov a\un f\ov e\un e}-2G^{\ov c\ov d\ov b\un f}G^{\ov a\un d\ov e\un e}+2G^{\ov c\ov d\ov e\un d}G^{\ov a\un e\ov b\un f}-2G^{\ov c\ov d\ov e\un e}G^{\ov a\un d\ov b\un f}\big)+G^{\ov a\un d}{}_{\ov c\un f}\big(G^{\ov c\un e}{}_{\ov d\un g}\{24F^{\un f\un g}{}_{\un h}F^{\un h\ov b\ov d}-8G^{\ov b\un f\ov d\un g}+32G^{\ov b\un g\ov d\un f}\}+G^{\ov b}{}_{\un g}{}^{\ov c}{}_{\un h}\{4F^{\un e\un f}{}_{\un i}F^{\un g\un h\un i}+8F^{\un e\un g}{}_{\un i}F^{\un f\un h\un i}\}-4F_{\un g}{}^{\ov b\ov c}F_{\ov d}{}^{\un f}{}_{\un h}\tilde G^{\ov d\un e\un g\un h}+F_{\un g}{}^{\ov b}{}_{\ov d}F^{\un g\ov c\ov d}G^{\un e\un f}-8G^{\ov b\ov c}{}_{\ov d\un g}\tilde G^{\ov d\un e\un f\un g}+4G_{\ov d\ov e}{}^{\ov b\un f}G^{\ov d\ov e\ov c\un e}%
+3G^{\ov b}{}_{\un g}{}^{\ov c\un f}G^{\un e\un g}\big)+F_{\un f\ov c\ov d}\big(F^{\un f}{}_{\un g\un h}\{2F^{\un e\un g}{}_{\un i}F^{\un h\ov a\ov b}G^{\ov c\un d\ov d\un i}+6G^{\ov a\un d\ov b\un g}G^{\ov c\un h\ov d\un e}-6G^{\ov a\un e\ov b\un g}G^{\ov c\un h\ov d\un d}\}+F^{\un f}{}_{\ov e\ov f}\{G^{\ov c\ov d\ov b\un d}G^{\ov e\ov f\ov a\un e}-\tfrac{1}{2}G^{\ov c\ov d\ov b\un e}G^{\ov e\ov f\ov a\un d}\}+F_{\un g}{}^{\ov b}{}_{\ov e}\{4G^{\ov c\ov d\ov a\un d}\tilde G^{\ov e\un f\un e\un g}-4G^{\ov c\ov d\ov a\un g}\tilde G^{\ov e\un f\un d\un e}\}\big)+F_{\ov c\un f\un g}\big(F_{\un h}{}^{\ov a}{}_{\ov d}\{G^{\ov b\un h\ov d\un f}\big[-24G^{\ov c\un e\un d\un g}+12G^{\ov c\un g\un d\un e}\big]-12G^{\ov b\un e\ov d\un f}G^{\ov c\un h\un d\un g}\}-4F^{\ov c\un g}{}_{\un h}G^{\ov a\ov b}{}_{\ov d}{}^{\un h}G^{\ov d\un e\un d\un f}+24F^{\un e\ov a}{}_{\ov d}G^{\ov b}{}_{\un h}{}^{\ov d\un f}G^{\ov c\un g\un d\un h}-2F^{\un e}{}_{\ov d\ov e}G^{\ov a\ov b\ov c\un g}G^{\ov d\un d\ov e\un f}-4F^{\un g\ov b\ov c}G_{\ov d\ov e}{}^{\ov a\un d}G^{\ov d\un e\ov e\un f}\big)+G^{\ov a}{}_{\un f}{}^{\ov b}{}_{\un g}\big(G_{\ov c}{}^{\un e\un d}{}_{\un h}\{-8\tilde G^{\ov c\un f\un g\un h}+8\tilde G^{\ov c\un h\un f\un g}\}+8G_{\ov c}{}^{\un f\un d}{}_{\un h}\tilde G^{\ov c\un g\un e\un h}-4G_{\ov c\un h}{}^{\un d\un e}\tilde G^{\ov c\un h\un f\un g}-8G_{\ov c\un h}{}^{\un e\un g}\tilde G^{\ov c\un f\un d\un h}+\tfrac{1}{4}G^{\un d\un f}G^{\un e\un g}-\tfrac{1}{4}G^{\un d\un g}G^{\un e\un f}\big)+G_{\ov c\ov d}{}^{\ov b}{}_{\un f}\big(-G^{\ov c\ov d\ov a\un d}G^{\un e\un f}+2G^{\ov c\ov d\ov a\un e}G^{\un d\un f}-8G^{\ov c\ov d}{}_{\ov e}{}^{\un d}G^{\ov a\un e\ov e\un f}+8G^{\ov c\un d\ov d}{}_{\un g}G^{\ov a\un e\un f\un g}-16G^{\ov c\un e\ov d}{}_{\un g}G^{\ov a\un d\un f\un g}\big)%
+G_{\ov c\un f}{}^{\un d}{}_{\un g}\big(4G^{\ov a\ov b\ov c\un f}G^{\un e\un g}-2G^{\ov a\ov b\ov c\un g}G^{\un e\un f}+12G^{\ov a}{}_{\ov d}{}^{\ov c\un f}G^{\ov b\un e\ov d\un g}+12G^{\ov a}{}_{\ov d}{}^{\ov c\un g}G^{\ov b\un f\ov d\un e}\big)+G^{\ov b}{}_{\un f\ov c\un g}\big(2G^{\ov a\un e\ov c\un f}G^{\un d\un g}-4G^{\ov a\un g\ov c\un d}G^{\un e\un f}\big)+4G^{\ov a\ov b}{}_{\ov c\un f}G_{\ov d\ov e}{}^{\ov c\un e}G^{\ov d\un d\ov e\un f}-4G^{\ov a}{}_{\ov c\ov d\un f}G^{\ov b\un d\ov c}{}_{\un g}\tilde G^{\ov d\un g\un e\un f}\big]$\allowbreak\ 
$+G_{\ov a\un d\un e\un f}\big[G^{\un e}{}_{\un g}\big(G^{\ov a\un d\un g}{}_{\un h}\{F_{\ov b}{}^{\un f}{}_{\un i}F^{\ov b\un h\un i}-\tfrac{1}{2}G^{\un f\un h}\}+G_{\un h\un i}\{F^{\ov a\un d\un i}F^{\un f\un g\un h}-F^{\ov a\un f\un i}F^{\un d\un g\un h}\}+\tfrac{1}{2}G^{\ov a\un d\un f}{}_{\un h}G^{\un g\un h}+\tfrac{1}{2}G^{\ov a}{}_{\un h}{}^{\un f\un g}G^{\un d\un h}\big)+G_{\ov b\ov c\ov d}{}^{\un e}\big(-G^{\ov b\ov c\ov d}{}_{\un g}G^{\ov a\un d\un f\un g}-2G^{\ov b\ov c}{}_{\ov e}{}^{\un f}G^{\ov d\ov e\ov a\un d}+4G^{\ov b}{}_{\ov e}{}^{\ov a\un d}G^{\ov c\ov e\ov d\un f}-8G^{\ov b}{}_{\ov e}{}^{\ov a\un f}G^{\ov c\ov e\ov d\un d}\big)+F_{\ov b\un g\un h}G^{\un g}{}_{\un i}\{F^{\ov a\un f\un h}\big[-2G^{\ov b\un d\un e\un i}+4G^{\ov b\un e\un d\un i}\big]-4F^{\ov a\un d\un h}G^{\ov b\un e\un f\un i}\}\big]$\allowbreak\ 
$+G_{\ov a\ov b\ov c\un d}\big[G_{\ov d\ov e\ov f\un e}\big(\tfrac{1}{4}G^{\ov a\ov b\ov f\un d}G^{\ov d\ov e\ov c\un e}+\tfrac{1}{4}G^{\ov a\ov b\ov f\un e}G^{\ov d\ov e\ov c\un d}+2G^{\ov a\ov d\ov c\un d}G^{\ov b\ov e\ov f\un e}+G^{\ov a\ov f\ov c\un d}G^{\ov d\ov e\ov b\un e}\big)+G_{\ov d\ov e}{}^{\ov c\un d}\big(-2G^{\ov a\ov d}{}_{\ov f\un e}G^{\ov b\ov e\ov f\un e}+4G^{\ov d}{}_{\ov f}{}^{\ov b}{}_{\un e}G^{\ov e\ov f\ov a\un e}\big)-\tfrac{1}{2}G^{\ov a\ov b}{}_{\ov d\un e}G_{\ov e\ov f}{}^{\ov c\un e}G^{\ov e\ov f\ov d\un d}\big]$
\end{flushleft}

\section{Brackets through cubic order}
\label{app:brackets}

Through cubic order the deformed brackets of \eqref{closure} can be written in the form
\begin{equation}
\Lambda_{12\,\ov a\ov b}=S_{12\,\ov a\ov b}-D_{\ov a}\xi_{12\,\ov b}+D_{\ov b}\xi_{12\,\ov a}+\xi_{12}^{C}\,F_{C\ov a\ov b}\,,\qquad
\Lambda_{12\,\un a\un b}=S_{12\,\un a\un b}-D_{\un a}\xi_{12\,\un b}+D_{\un b}\xi_{12\,\un a}+\xi_{12}^{C}\,F_{C\un a\un b}\,,
\label{LamS}
\end{equation}
where $\xi_{12\,A}=E^{M}{}_{A}\,\xi_{12\,M}$ are the flat components of the generalized vector $\xi_{12}$ and the index $C$ runs over both sectors. The $\xi$-dependent terms compensate the rotation of the flat frame induced by the generalized diffeomorphism: the generalized Lie derivative acts on the frame as
\begin{equation}
\delta_{\xi}E_{M}{}^{A}=E_{M}{}^{B}\big(D_{B}\xi^{A}-D^{A}\xi_{B}-\xi^{C}F_{CB}{}^{A}\big)\,,
\label{gldflat}
\end{equation}
so that in the commutator the frame is rotated by $S_{12}$ alone. The remaining part $S_{12}$ is bilinear in the parameters,
\begin{align}
S_{12\,\ov a\ov b}={}&\Lambda_{2\,\ov a\ov c}\Lambda_{1}{}^{\ov c}{}_{\ov b}
-\frac{b^{2}}{4}\,D_{\ov a}\Lambda_{2\,\ov c\ov d}\,D_{\ov b}\Lambda_{1\,\ov e\ov f}\,F_{\un g}{}^{\ov c\ov d}F^{\un g\ov e\ov f}-(1\leftrightarrow2)+b^{3}S^{(3)}_{12\,\ov a\ov b}\,,\nonumber\\
S_{12\,\un a\un b}={}&\Lambda_{2\,\un a\un c}\Lambda_{1}{}^{\un c}{}_{\un b}
-\frac{b^{2}}{4}\,D_{\ov c}\Lambda_{2\,\ov e\ov f}\,D^{\ov c}\Lambda_{1\,\ov g\ov h}\,F_{\un a}{}^{\ov e\ov f}F_{\un b}{}^{\ov g\ov h}-(1\leftrightarrow2)+b^{3}S^{(3)}_{12\,\un a\un b}\,,
\label{S012}
\end{align}
with no term of order $b$. The structure of $S_{12}$ is fixed by the commutator: since the barred and unbarred components of the generator of \eqref{gGS3} are the undeformed $\Lambda$, and $\Delta$ depends on $\Lambda$ only through its derivatives, the diagonal components of the commutator are products,
\begin{equation}
S_{12\,\ov a\ov b}=-[\Lambda_{1},\Lambda_{2}]_{\ov a\ov b}+\Delta_{1\,\un c\ov a}\Delta_{2}{}^{\un c}{}_{\ov b}-\Delta_{2\,\un c\ov a}\Delta_{1}{}^{\un c}{}_{\ov b}\,,\qquad
S_{12\,\un a\un b}=-[\Lambda_{1},\Lambda_{2}]_{\un a\un b}+\Delta_{1\,\un a\ov c}\Delta_{2\,\un b}{}^{\ov c}-\Delta_{2\,\un a\ov c}\Delta_{1\,\un b}{}^{\ov c}\,,
\label{Sprod}
\end{equation}
with $\Delta_{i}=\Delta(\Lambda_{i})$ the full mixed component; the $O(b^{2})$ term of \eqref{S012} is the product of two first-order components, and $S^{(3)}_{12}$ collects the products $\Delta^{(1)}\Delta^{(2)}$ and $\Delta^{(2)}\Delta^{(1)}$. The generalized vector is
\begin{align}
\xi_{12}^{M}={}&\frac{b}{4}\,\Lambda_{2\,\ov c\ov d}\,\partial^{M}\Lambda_{1}{}^{\ov c\ov d}
+\frac{b^{2}}{2}\,\Lambda_{2\,\ov e\ov f}\,\partial^{M}\big(D_{\un c}\Lambda_{1}{}^{\ov e}{}_{\ov d}\,F^{\un c\ov d\ov f}\big)
+\frac{b^{2}}{4}\,D_{\ov c}\Lambda_{2\,\ov e\ov f}\,\partial^{M}D^{\ov c}\Lambda_{1}{}^{\ov e\ov f}-(1\leftrightarrow2)+b^{3}\xi_{12}^{(3)M}\,,
\label{xi012}
\end{align}
in the normalization of \eqref{gGS1} and with $\delta_{\xi}$ the generalized Lie derivative,
\begin{equation}
\delta_{\xi}E^{M}{}_{A}=\xi^{P}\partial_{P}E^{M}{}_{A}+(\partial^{M}\xi_{P}-\partial_{P}\xi^{M})E^{P}{}_{A}\,.
\end{equation}
The vector $\xi_{12}$ is defined up to a trivial parameter $\partial^{M}\vartheta$, which drops out of $\delta_{\xi_{12}}$ and, by the identity $[D_{A},D_{B}]\vartheta=F_{AB}{}^{C}D_{C}\vartheta$, also of \eqref{LamS}. Through second order, \eqref{LamS}--\eqref{xi012} reproduce the brackets of \cite{BLM2}: the terms $\frac{b}{2}D\Lambda_{1}D\Lambda_{2}$, $\frac{b^{2}}{2}DD\Lambda_{1}DD\Lambda_{2}$ and $\frac{b^{2}}{2}D(D\Lambda_{1}F)D\Lambda_{2}$ of $\Lambda_{12}$ are generated by $\xi_{12}$ through \eqref{LamS}, and only the $D\Lambda_{1}D\Lambda_{2}FF$ terms belong to $S_{12}$. The cubic terms are the new result of this appendix. They follow from \eqref{exactbracket}: $S^{(3)}_{12}$ is the cubic term of the composition of the extended parameters $\Gamma(\Lambda)$ projected onto the double Lorentz algebra, and $\xi^{(3)}_{12}$ is the cubic term of the C-bracket of the gauge components of the extended generalized vectors, $\xi_{12}^{M}\propto\xi_{1}^{\tilde\mu}\partial^{M}\xi_{2\tilde\mu}-(1\leftrightarrow2)$, with the internal contraction replaced by a trace over the extended Lorentz algebra and solved with the cyclic relation \eqref{cyclicgeneral}, exactly as for the transformation itself.

The cubic-order term of $S_{12}$ is
{\small
\begin{align}
S^{(3)}_{12\,\ov a\ov b}={}&F_{\un c\ov c\ov d}\,D_{\ov a}\Lambda_{2}^{\ov c\ov d}\Big[-\tfrac{1}{4}D_{\ov b}D_{\ov e}\Lambda_{1\,\ov f\ov g}\big(F^{\ov e}{}_{\un d}{}^{\un c}\,F^{\un d\ov f\ov g}+D^{\ov e}F^{\un c\ov f\ov g}\big)+\tfrac{1}{4}F^{\un c}{}_{\ov e\ov f}\,F_{\un d\ov g}{}^{\ov f}\big(F^{\un d}{}_{\ov h}{}^{\ov g}\,D_{\ov b}\Lambda_{1}^{\ov h\ov e}-F^{\un d}{}_{\ov h}{}^{\ov e}\,D_{\ov b}\Lambda_{1}^{\ov h\ov g}\big)\nonumber\\
&\qquad+\tfrac{1}{4}F_{\un d\ov e\ov f}\,D_{\ov b}\Lambda_{1}^{\ov e}{}_{\ov g}\big(-F^{\un c\un d}{}_{\un e}\,F^{\un e\ov g\ov f}+D^{\un c}F^{\un d\ov g\ov f}-2\,D^{\un d}F^{\un c\ov g\ov f}\big)\nonumber\\
&\qquad-\tfrac{1}{4}F^{\un c}{}_{\ov e\ov f}\big(D_{\ov b}D_{\un d}\Lambda_{1}^{\ov e}{}_{\ov g}\,F^{\un d\ov g\ov f}+D_{\un d}\Lambda_{1}^{\ov e}{}_{\ov g}\,D_{\ov b}F^{\un d\ov g\ov f}\big)\Big]\nonumber\\
&-\tfrac{1}{4}D_{\ov a}D_{\ov c}\Lambda_{2\,\ov d\ov e}\big(F^{\ov c}{}_{\un c\un d}\,F^{\un c\ov d\ov e}\,F^{\un d}{}_{\ov f\ov g}+D^{\ov c}F_{\un c}{}^{\ov d\ov e}\,F^{\un c}{}_{\ov f\ov g}\big)D_{\ov b}\Lambda_{1}^{\ov f\ov g}\nonumber\\
&+\tfrac{1}{4}F_{\un c\ov c\ov d}\,F_{\un d\ov e}{}^{\ov d}\big(F^{\un d}{}_{\ov f}{}^{\ov e}\,D_{\ov a}\Lambda_{2}^{\ov f\ov c}-F^{\un d}{}_{\ov f}{}^{\ov c}\,D_{\ov a}\Lambda_{2}^{\ov f\ov e}\big)F^{\un c}{}_{\ov g\ov h}\,D_{\ov b}\Lambda_{1}^{\ov g\ov h}\nonumber\\
&+\tfrac{1}{4}F_{\un c\ov c\ov d}\,D_{\ov a}\Lambda_{2}^{\ov c}{}_{\ov e}\big(-F_{\un d}{}^{\un c}{}_{\un e}\,F^{\un e\ov e\ov d}+D_{\un d}F^{\un c\ov e\ov d}-2\,D^{\un c}F_{\un d}{}^{\ov e\ov d}\big)F^{\un d}{}_{\ov f\ov g}\,D_{\ov b}\Lambda_{1}^{\ov f\ov g}\nonumber\\
&-\tfrac{1}{4}F_{\un c\ov c\ov d}\big(D_{\ov a}D_{\un d}\Lambda_{2}^{\ov c}{}_{\ov e}\,F^{\un d\ov e\ov d}+D_{\un d}\Lambda_{2}^{\ov c}{}_{\ov e}\,D_{\ov a}F^{\un d\ov e\ov d}\big)F^{\un c}{}_{\ov f\ov g}\,D_{\ov b}\Lambda_{1}^{\ov f\ov g}-(1\leftrightarrow2)\,,\label{S3bar}
\end{align}

\begin{align}
S^{(3)}_{12\,\un a\un b}={}&F_{\un a\ov c\ov d}\,D_{\ov e}\Lambda_{2}^{\ov c\ov d}\Big[-\tfrac{1}{4}D^{\ov e}D_{\ov f}\Lambda_{1\,\ov g\ov h}\big(F^{\ov f}{}_{\un c\un b}\,F^{\un c\ov g\ov h}+D^{\ov f}F_{\un b}{}^{\ov g\ov h}\big)+\tfrac{1}{4}F_{\un b\ov f\ov g}\,F_{\un c\ov h}{}^{\ov g}\big(F^{\un c}{}_{\ov i}{}^{\ov h}\,D^{\ov e}\Lambda_{1}^{\ov i\ov f}-F^{\un c}{}_{\ov i}{}^{\ov f}\,D^{\ov e}\Lambda_{1}^{\ov i\ov h}\big)\nonumber\\
&\qquad+\tfrac{1}{4}F_{\un c\ov f\ov g}\,D^{\ov e}\Lambda_{1}^{\ov f}{}_{\ov h}\big(-F_{\un b}{}^{\un c}{}_{\un d}\,F^{\un d\ov h\ov g}+D_{\un b}F^{\un c\ov h\ov g}-2\,D^{\un c}F_{\un b}{}^{\ov h\ov g}\big)\nonumber\\
&\qquad-\tfrac{1}{4}F_{\un b\ov f\ov g}\big(D^{\ov e}D_{\un c}\Lambda_{1}^{\ov f}{}_{\ov h}\,F^{\un c\ov h\ov g}+D_{\un c}\Lambda_{1}^{\ov f}{}_{\ov h}\,D^{\ov e}F^{\un c\ov h\ov g}\big)\Big]\nonumber\\
&-\tfrac{1}{4}D_{\ov c}D_{\ov d}\Lambda_{2\,\ov e\ov f}\big(F^{\ov d}{}_{\un c\un a}\,F^{\un c\ov e\ov f}+D^{\ov d}F_{\un a}{}^{\ov e\ov f}\big)F_{\un b\ov g\ov h}\,D^{\ov c}\Lambda_{1}^{\ov g\ov h}\nonumber\\
&+\tfrac{1}{4}F_{\un a\ov c\ov d}\,F_{\un c\ov e}{}^{\ov d}\big(F^{\un c}{}_{\ov f}{}^{\ov e}\,D_{\ov g}\Lambda_{2}^{\ov f\ov c}-F^{\un c}{}_{\ov f}{}^{\ov c}\,D_{\ov g}\Lambda_{2}^{\ov f\ov e}\big)F_{\un b\ov h\ov i}\,D^{\ov g}\Lambda_{1}^{\ov h\ov i}\nonumber\\
&+\tfrac{1}{4}F_{\un c\ov c\ov d}\,D_{\ov e}\Lambda_{2}^{\ov c}{}_{\ov f}\big(-F_{\un a}{}^{\un c}{}_{\un d}\,F^{\un d\ov f\ov d}+D_{\un a}F^{\un c\ov f\ov d}-2\,D^{\un c}F_{\un a}{}^{\ov f\ov d}\big)F_{\un b\ov g\ov h}\,D^{\ov e}\Lambda_{1}^{\ov g\ov h}\nonumber\\
&-\tfrac{1}{4}F_{\un a\ov c\ov d}\big(D_{\ov e}D_{\un c}\Lambda_{2}^{\ov c}{}_{\ov f}\,F^{\un c\ov f\ov d}+D_{\un c}\Lambda_{2}^{\ov c}{}_{\ov f}\,D_{\ov e}F^{\un c\ov f\ov d}\big)F_{\un b\ov g\ov h}\,D^{\ov e}\Lambda_{1}^{\ov g\ov h}-(1\leftrightarrow2)\,,\label{S3un}
\end{align}
}

and the cubic-order term of $\xi_{12}$, in a representative modulo trivial parameters chosen so that every term has the form $X_{2}\,\partial^{M}(Y_{1})$ with $\Lambda_{2}$ in $X_{2}$ and $\Lambda_{1}$ in $Y_{1}$, is
{\small
\begin{align}
\xi^{(3)M}_{12}={}&-\tfrac{1}{4}D_{\ov c}D_{\ov d}\Lambda_{2\,\ov e\ov f}\,\partial^{M}\big(D^{\ov c}D^{\ov d}\Lambda_{1}{}^{\ov f\ov e}\big)+\tfrac{1}{8}D_{\ov c}\Lambda_{2\,\ov d\ov e}\,F_{\un c}{}^{\ov e\ov d}\,F^{\un c}{}_{\ov f\ov g}\,\partial^{M}\big(D^{\ov c}\Lambda_{1}{}^{\ov g\ov f}\big)\nonumber\\
&-\tfrac{1}{2}F_{\ov c\un c\un d}\,F^{\un c}{}_{\ov d\ov e}\,D^{\un d}\Lambda_{2}{}_{\ov f}{}^{\ov d}\,\partial^{M}\big(D^{\ov c}\Lambda_{1}{}^{\ov e\ov f}\big)+D_{\ov c}\Lambda_{2\,\ov d\ov e}\,\partial^{M}\Big(-\tfrac{1}{2}D^{\ov c}D_{\un c}\Lambda_{1}{}^{\ov e}{}_{\ov f}\,F^{\un c\ov f\ov d}-D_{\un c}\Lambda_{1}{}^{\ov e}{}_{\ov f}\,D^{\ov c}F^{\un c\ov f\ov d}\nonumber\\
&\qquad-\tfrac{1}{4}D_{\un c}\Lambda_{1}{}^{\ov c}{}_{\ov f}\,D^{\ov f}F^{\un c\ov e\ov d}-\tfrac{1}{4}F_{\un c\ov f}{}^{\ov c}\,D^{\un c}D^{\ov f}\Lambda_{1}{}^{\ov e\ov d}-\tfrac{1}{4}D_{\un c}\Lambda_{1}{}^{\ov c}{}_{\ov f}\,F^{\ov f}{}_{\un d}{}^{\un c}\,F^{\un d\ov e\ov d}\Big)\nonumber\\
&+F_{\un c\ov c\ov d}\Big[\tfrac{1}{2}D^{\un c}D_{\ov e}\Lambda_{2}{}^{\ov d}{}_{\ov f}\,\partial^{M}\big(D^{\ov e}\Lambda_{1}{}^{\ov f\ov c}\big)+\tfrac{1}{4}D^{\un c}\Lambda_{2}{}^{\ov d}{}_{\ov e}\,\partial^{M}\big(D_{\un d}\Lambda_{1}{}^{\ov e}{}_{\ov f}\,F^{\un d\ov f\ov c}-F_{\un d}{}^{\ov e}{}_{\ov f}\,D^{\un d}\Lambda_{1}{}^{\ov f\ov c}\big)\nonumber\\
&\qquad-\tfrac{1}{32}D^{\un c}\Lambda_{2\,\ov e\ov f}\,\partial^{M}\big(D_{\un d}\Lambda_{1}{}^{\ov d\ov c}\,F^{\un d\ov f\ov e}-F_{\un d}{}^{\ov d\ov c}\,D^{\un d}\Lambda_{1}{}^{\ov f\ov e}\big)\nonumber\\
&\qquad+\tfrac{1}{4}D^{\un c}\Lambda_{2}{}^{\ov d}{}_{\ov e}\,F_{\un d\ov f\ov g}\,F^{\un d\ov g\ov c}\,\partial^{M}\big(\Lambda_{1}{}^{\ov e\ov f}\big)+\tfrac{1}{2}F_{\un d}{}^{\ov d}{}_{\ov e}\,D^{\un c}\Lambda_{2\,\ov f\ov g}\,F^{\un d\ov g\ov c}\,\partial^{M}\big(\Lambda_{1}{}^{\ov e\ov f}\big)\nonumber\\
&\qquad+\tfrac{1}{4}F_{\un d}{}^{\ov d}{}_{\ov e}\,F^{\un d\ov e}{}_{\ov f}\,D^{\un c}\Lambda_{2}{}^{\ov f}{}_{\ov g}\,\partial^{M}\big(\Lambda_{1}{}^{\ov g\ov c}\big)\nonumber\\
&\qquad+\tfrac{1}{16}F_{\un d\ov e}{}^{\ov c}\,D^{\un c}\Lambda_{2\,\ov f\ov g}\,F^{\un d\ov g\ov f}\,\partial^{M}\big(\Lambda_{1}{}^{\ov d\ov e}\big)-\tfrac{1}{16}D_{\un d}\Lambda_{2}{}_{\ov e}{}^{\ov c}\,F^{\un d}{}_{\ov f\ov g}\,F^{\un c\ov g\ov f}\,\partial^{M}\big(\Lambda_{1}{}^{\ov d\ov e}\big)\Big]\nonumber\\
&+\Lambda_{2\,\ov c\ov d}\,\partial^{M}\Big(-\tfrac{1}{4}D_{\un c}D^{\ov d}\Lambda_{1\,\ov e\ov f}\,D^{\ov c}F^{\un c\ov f\ov e}-\tfrac{1}{2}D_{\un c}D_{\ov e}\Lambda_{1}{}^{\ov d}{}_{\ov f}\,D^{\ov e}F^{\un c\ov f\ov c}\nonumber\\
&\qquad-\tfrac{1}{4}F^{\ov c}{}_{\un c\un d}\,D^{\un d}D^{\ov d}\Lambda_{1\,\ov e\ov f}\,F^{\un c\ov f\ov e}-\tfrac{1}{4}D_{\un c}D_{\un d}\Lambda_{1}{}^{\ov d}{}_{\ov e}\,F^{\un d\ov e}{}_{\ov f}\,F^{\un c\ov f\ov c}\nonumber\\
&\qquad+\tfrac{1}{4}D_{\un c}\Lambda_{1}{}^{\ov d}{}_{\ov e}\big(D^{\un c}F_{\un d}{}^{\ov e}{}_{\ov f}\,F^{\un d\ov f\ov c}-F_{\un d}{}^{\ov e}{}_{\ov f}\,D^{\un c}F^{\un d\ov f\ov c}-3\,D_{\un d}F^{\un c\ov e}{}_{\ov f}\,F^{\un d\ov f\ov c}+2\,F_{\un d}{}^{\ov e}{}_{\ov f}\,D^{\un d}F^{\un c\ov f\ov c}\big)\nonumber\\
&\qquad-\tfrac{1}{2}F_{\ov e\un c\un d}\,D^{\un d}D^{\ov e}\Lambda_{1}{}^{\ov d}{}_{\ov f}\,F^{\un c\ov f\ov c}+\tfrac{1}{4}F_{\un c}{}^{\ov d}{}_{\ov e}\big(D_{\un d}D^{\un c}\Lambda_{1}{}^{\ov e}{}_{\ov f}\,F^{\un d\ov f\ov c}+D_{\un d}\Lambda_{1}{}^{\ov e}{}_{\ov f}\,D^{\un c}F^{\un d\ov f\ov c}\big)\nonumber\\
&\qquad+\tfrac{1}{2}F_{\un c\un d\un e}\,D^{\un c}\Lambda_{1}{}^{\ov d}{}_{\ov e}\,F^{\un d\ov e}{}_{\ov f}\,F^{\un e\ov f\ov c}\Big)-(1\leftrightarrow2)\,.\label{xi3}
\end{align}
}

Here $\partial^{M}$ acts on everything inside the parentheses.

The brackets of the Lorentz parameters follow from \eqref{LamS}. Every term of \eqref{xi012} and \eqref{xi3} has the form $\xi_{12}^{M}=X\,\partial^{M}Y$, for which $\xi_{12\,A}=X\,D_{A}Y$. In \eqref{LamS} the terms with two derivatives of $Y$ combine into the commutator $[D_{A},D_{B}]Y=F_{AB}{}^{C}D_{C}Y$, which cancels against the last term, and one is left with
\begin{equation}
\Lambda_{12\,\ov a\ov b}=S_{12\,\ov a\ov b}-2\,D_{[\ov a}X\,D_{\ov b]}Y\,,\qquad
\Lambda_{12\,\un a\un b}=S_{12\,\un a\un b}-2\,D_{[\un a}X\,D_{\un b]}Y\,,
\label{LamXY}
\end{equation}
with a sum over the terms of $\xi_{12}$ and with antisymmetrizations of weight one. At first order this gives
\begin{equation}
\Lambda^{(1)}_{12\,\ov a\ov b}=-\tfrac12\,D_{[\ov a}\Lambda_{2\,\ov c\ov d}\,D_{\ov b]}\Lambda_{1}{}^{\ov c\ov d}-(1\leftrightarrow2)\,,\qquad
\Lambda^{(1)}_{12\,\un a\un b}=-\tfrac12\,D_{[\un a}\Lambda_{2\,\ov c\ov d}\,D_{\un b]}\Lambda_{1}{}^{\ov c\ov d}-(1\leftrightarrow2)\,,
\end{equation}
and at cubic order, with \eqref{S3bar}, \eqref{S3un} and \eqref{xi3},
{\small
\begin{align}
\Lambda^{(3)}_{12\,\ov a\ov b}={}&S^{(3)}_{12\,\ov a\ov b}+\Big[D_{[\ov a}\big(D_{\ov c}D_{\ov d}\Lambda_{2\,\ov e\ov f}\big)\,D_{\ov b]}\big(\tfrac{1}{2}D^{\ov c}D^{\ov d}\Lambda_{1}{}^{\ov f\ov e}\big)\nonumber\\
&+D_{[\ov a}\big(D_{\ov c}\Lambda_{2\,\ov d\ov e}\,F_{\un c}{}^{\ov e\ov d}\,F^{\un c}{}_{\ov f\ov g}\big)\,D_{\ov b]}\big(-\tfrac{1}{4}D^{\ov c}\Lambda_{1}{}^{\ov g\ov f}\big)\nonumber\\
&+D_{[\ov a}\big(F_{\ov c\un c\un d}\,F^{\un c}{}_{\ov d\ov e}\,D^{\un d}\Lambda_{2\,\ov f}{}^{\ov d}\big)\,D_{\ov b]}\big(D^{\ov c}\Lambda_{1}{}^{\ov e\ov f}\big)\nonumber\\
&+D_{[\ov a}\big(D_{\ov c}\Lambda_{2\,\ov d\ov e}\big)\,D_{\ov b]}\big(D^{\ov c}D_{\un c}\Lambda_{1}{}^{\ov e}{}_{\ov f}\,F^{\un c\ov f\ov d}+2D_{\un c}\Lambda_{1}{}^{\ov e}{}_{\ov f}\,D^{\ov c}F^{\un c\ov f\ov d}\nonumber\\
&\qquad\quad +\tfrac{1}{2}D_{\un c}\Lambda_{1}{}^{\ov c}{}_{\ov f}\,D^{\ov f}F^{\un c\ov e\ov d}+\tfrac{1}{2}F_{\un c\ov f}{}^{\ov c}\,D^{\un c}D^{\ov f}\Lambda_{1}{}^{\ov e\ov d}\nonumber\\
&\qquad\quad +\tfrac{1}{2}D_{\un c}\Lambda_{1}{}^{\ov c}{}_{\ov f}\,F^{\ov f}{}_{\un d}{}^{\un c}\,F^{\un d\ov e\ov d}\big)\nonumber\\
&+D_{[\ov a}\big(F_{\un c\ov c\ov d}\,D^{\un c}D_{\ov e}\Lambda_{2}{}^{\ov d}{}_{\ov f}\big)\,D_{\ov b]}\big(-D^{\ov e}\Lambda_{1}{}^{\ov f\ov c}\big)\nonumber\\
&+D_{[\ov a}\big(F_{\un c\ov c\ov d}\,D^{\un c}\Lambda_{2}{}^{\ov d}{}_{\ov e}\big)\,D_{\ov b]}\big(-\tfrac{1}{2}D_{\un d}\Lambda_{1}{}^{\ov e}{}_{\ov f}\,F^{\un d\ov f\ov c}+\tfrac{1}{2}F_{\un d}{}^{\ov e}{}_{\ov f}\,D^{\un d}\Lambda_{1}{}^{\ov f\ov c}\big)\nonumber\\
&+D_{[\ov a}\big(F_{\un c\ov c\ov d}\,D^{\un c}\Lambda_{2\,\ov e\ov f}\big)\,D_{\ov b]}\big(\tfrac{1}{16}D_{\un d}\Lambda_{1}{}^{\ov d\ov c}\,F^{\un d\ov f\ov e}-\tfrac{1}{16}F_{\un d}{}^{\ov d\ov c}\,D^{\un d}\Lambda_{1}{}^{\ov f\ov e}\big)\nonumber\\
&+D_{[\ov a}\big(F_{\un c\ov c\ov d}\,D^{\un c}\Lambda_{2}{}^{\ov d}{}_{\ov e}\,F_{\un d\ov f\ov g}\,F^{\un d\ov g\ov c}\big)\,D_{\ov b]}\big(-\tfrac{1}{2}\Lambda_{1}{}^{\ov e\ov f}\big)\nonumber\\
&+D_{[\ov a}\big(F_{\un c\ov c\ov d}\,F_{\un d}{}^{\ov d}{}_{\ov e}\,D^{\un c}\Lambda_{2\,\ov f\ov g}\,F^{\un d\ov g\ov c}\big)\,D_{\ov b]}\big(-\Lambda_{1}{}^{\ov e\ov f}\big)\nonumber\\
&+D_{[\ov a}\big(F_{\un c\ov c\ov d}\,F_{\un d}{}^{\ov d}{}_{\ov e}\,F^{\un d\ov e}{}_{\ov f}\,D^{\un c}\Lambda_{2}{}^{\ov f}{}_{\ov g}\big)\,D_{\ov b]}\big(-\tfrac{1}{2}\Lambda_{1}{}^{\ov g\ov c}\big)\nonumber\\
&+D_{[\ov a}\big(F_{\un c\ov c\ov d}\,F_{\un d\ov e}{}^{\ov c}\,D^{\un c}\Lambda_{2\,\ov f\ov g}\,F^{\un d\ov g\ov f}\big)\,D_{\ov b]}\big(-\tfrac{1}{8}\Lambda_{1}{}^{\ov d\ov e}\big)\nonumber\\
&+D_{[\ov a}\big(F_{\un c\ov c\ov d}\,D_{\un d}\Lambda_{2\,\ov e}{}^{\ov c}\,F^{\un d}{}_{\ov f\ov g}\,F^{\un c\ov g\ov f}\big)\,D_{\ov b]}\big(\tfrac{1}{8}\Lambda_{1}{}^{\ov d\ov e}\big)\nonumber\\
&+D_{[\ov a}\big(\Lambda_{2\,\ov c\ov d}\big)\,D_{\ov b]}\big(\tfrac{1}{2}D_{\un c}D^{\ov d}\Lambda_{1\,\ov e\ov f}\,D^{\ov c}F^{\un c\ov f\ov e}+D_{\un c}D_{\ov e}\Lambda_{1}{}^{\ov d}{}_{\ov f}\,D^{\ov e}F^{\un c\ov f\ov c}\nonumber\\
&\qquad\quad +\tfrac{1}{2}F^{\ov c}{}_{\un c\un d}\,D^{\un d}D^{\ov d}\Lambda_{1\,\ov e\ov f}\,F^{\un c\ov f\ov e}+\tfrac{1}{2}D_{\un c}D_{\un d}\Lambda_{1}{}^{\ov d}{}_{\ov e}\,F^{\un d\ov e}{}_{\ov f}\,F^{\un c\ov f\ov c}\nonumber\\
&\qquad\quad -\tfrac{1}{2}D_{\un c}\Lambda_{1}{}^{\ov d}{}_{\ov e}\,D^{\un c}F_{\un d}{}^{\ov e}{}_{\ov f}\,F^{\un d\ov f\ov c}+\tfrac{1}{2}D_{\un c}\Lambda_{1}{}^{\ov d}{}_{\ov e}\,F_{\un d}{}^{\ov e}{}_{\ov f}\,D^{\un c}F^{\un d\ov f\ov c}\nonumber\\
&\qquad\quad +\tfrac{3}{2}D_{\un c}\Lambda_{1}{}^{\ov d}{}_{\ov e}\,D_{\un d}F^{\un c\ov e}{}_{\ov f}\,F^{\un d\ov f\ov c}-D_{\un c}\Lambda_{1}{}^{\ov d}{}_{\ov e}\,F_{\un d}{}^{\ov e}{}_{\ov f}\,D^{\un d}F^{\un c\ov f\ov c}\nonumber\\
&\qquad\quad +F_{\ov e\un c\un d}\,D^{\un d}D^{\ov e}\Lambda_{1}{}^{\ov d}{}_{\ov f}\,F^{\un c\ov f\ov c}-\tfrac{1}{2}F_{\un c}{}^{\ov d}{}_{\ov e}\,D_{\un d}D^{\un c}\Lambda_{1}{}^{\ov e}{}_{\ov f}\,F^{\un d\ov f\ov c}\nonumber\\
&\qquad\quad -\tfrac{1}{2}F_{\un c}{}^{\ov d}{}_{\ov e}\,D_{\un d}\Lambda_{1}{}^{\ov e}{}_{\ov f}\,D^{\un c}F^{\un d\ov f\ov c}-F_{\un c\un d\un e}\,D^{\un c}\Lambda_{1}{}^{\ov d}{}_{\ov e}\,F^{\un d\ov e}{}_{\ov f}\,F^{\un e\ov f\ov c}\big)\nonumber\\
&\quad-(1\leftrightarrow2)\Big]\,,\label{Lam3bar}
\end{align}

\begin{align}
\Lambda^{(3)}_{12\,\un a\un b}={}&S^{(3)}_{12\,\un a\un b}+\Big[D_{[\un a}\big(D_{\ov c}D_{\ov d}\Lambda_{2\,\ov e\ov f}\big)\,D_{\un b]}\big(\tfrac{1}{2}D^{\ov c}D^{\ov d}\Lambda_{1}{}^{\ov f\ov e}\big)\nonumber\\
&+D_{[\un a}\big(D_{\ov c}\Lambda_{2\,\ov d\ov e}\,F_{\un c}{}^{\ov e\ov d}\,F^{\un c}{}_{\ov f\ov g}\big)\,D_{\un b]}\big(-\tfrac{1}{4}D^{\ov c}\Lambda_{1}{}^{\ov g\ov f}\big)\nonumber\\
&+D_{[\un a}\big(F_{\ov c\un c\un d}\,F^{\un c}{}_{\ov d\ov e}\,D^{\un d}\Lambda_{2\,\ov f}{}^{\ov d}\big)\,D_{\un b]}\big(D^{\ov c}\Lambda_{1}{}^{\ov e\ov f}\big)\nonumber\\
&+D_{[\un a}\big(D_{\ov c}\Lambda_{2\,\ov d\ov e}\big)\,D_{\un b]}\big(D^{\ov c}D_{\un c}\Lambda_{1}{}^{\ov e}{}_{\ov f}\,F^{\un c\ov f\ov d}+2D_{\un c}\Lambda_{1}{}^{\ov e}{}_{\ov f}\,D^{\ov c}F^{\un c\ov f\ov d}\nonumber\\
&\qquad\quad +\tfrac{1}{2}D_{\un c}\Lambda_{1}{}^{\ov c}{}_{\ov f}\,D^{\ov f}F^{\un c\ov e\ov d}+\tfrac{1}{2}F_{\un c\ov f}{}^{\ov c}\,D^{\un c}D^{\ov f}\Lambda_{1}{}^{\ov e\ov d}\nonumber\\
&\qquad\quad +\tfrac{1}{2}D_{\un c}\Lambda_{1}{}^{\ov c}{}_{\ov f}\,F^{\ov f}{}_{\un d}{}^{\un c}\,F^{\un d\ov e\ov d}\big)\nonumber\\
&+D_{[\un a}\big(F_{\un c\ov c\ov d}\,D^{\un c}D_{\ov e}\Lambda_{2}{}^{\ov d}{}_{\ov f}\big)\,D_{\un b]}\big(-D^{\ov e}\Lambda_{1}{}^{\ov f\ov c}\big)\nonumber\\
&+D_{[\un a}\big(F_{\un c\ov c\ov d}\,D^{\un c}\Lambda_{2}{}^{\ov d}{}_{\ov e}\big)\,D_{\un b]}\big(-\tfrac{1}{2}D_{\un d}\Lambda_{1}{}^{\ov e}{}_{\ov f}\,F^{\un d\ov f\ov c}+\tfrac{1}{2}F_{\un d}{}^{\ov e}{}_{\ov f}\,D^{\un d}\Lambda_{1}{}^{\ov f\ov c}\big)\nonumber\\
&+D_{[\un a}\big(F_{\un c\ov c\ov d}\,D^{\un c}\Lambda_{2\,\ov e\ov f}\big)\,D_{\un b]}\big(\tfrac{1}{16}D_{\un d}\Lambda_{1}{}^{\ov d\ov c}\,F^{\un d\ov f\ov e}-\tfrac{1}{16}F_{\un d}{}^{\ov d\ov c}\,D^{\un d}\Lambda_{1}{}^{\ov f\ov e}\big)\nonumber\\
&+D_{[\un a}\big(F_{\un c\ov c\ov d}\,D^{\un c}\Lambda_{2}{}^{\ov d}{}_{\ov e}\,F_{\un d\ov f\ov g}\,F^{\un d\ov g\ov c}\big)\,D_{\un b]}\big(-\tfrac{1}{2}\Lambda_{1}{}^{\ov e\ov f}\big)\nonumber\\
&+D_{[\un a}\big(F_{\un c\ov c\ov d}\,F_{\un d}{}^{\ov d}{}_{\ov e}\,D^{\un c}\Lambda_{2\,\ov f\ov g}\,F^{\un d\ov g\ov c}\big)\,D_{\un b]}\big(-\Lambda_{1}{}^{\ov e\ov f}\big)\nonumber\\
&+D_{[\un a}\big(F_{\un c\ov c\ov d}\,F_{\un d}{}^{\ov d}{}_{\ov e}\,F^{\un d\ov e}{}_{\ov f}\,D^{\un c}\Lambda_{2}{}^{\ov f}{}_{\ov g}\big)\,D_{\un b]}\big(-\tfrac{1}{2}\Lambda_{1}{}^{\ov g\ov c}\big)\nonumber\\
&+D_{[\un a}\big(F_{\un c\ov c\ov d}\,F_{\un d\ov e}{}^{\ov c}\,D^{\un c}\Lambda_{2\,\ov f\ov g}\,F^{\un d\ov g\ov f}\big)\,D_{\un b]}\big(-\tfrac{1}{8}\Lambda_{1}{}^{\ov d\ov e}\big)\nonumber\\
&+D_{[\un a}\big(F_{\un c\ov c\ov d}\,D_{\un d}\Lambda_{2\,\ov e}{}^{\ov c}\,F^{\un d}{}_{\ov f\ov g}\,F^{\un c\ov g\ov f}\big)\,D_{\un b]}\big(\tfrac{1}{8}\Lambda_{1}{}^{\ov d\ov e}\big)\nonumber\\
&+D_{[\un a}\big(\Lambda_{2\,\ov c\ov d}\big)\,D_{\un b]}\big(\tfrac{1}{2}D_{\un c}D^{\ov d}\Lambda_{1\,\ov e\ov f}\,D^{\ov c}F^{\un c\ov f\ov e}+D_{\un c}D_{\ov e}\Lambda_{1}{}^{\ov d}{}_{\ov f}\,D^{\ov e}F^{\un c\ov f\ov c}\nonumber\\
&\qquad\quad +\tfrac{1}{2}F^{\ov c}{}_{\un c\un d}\,D^{\un d}D^{\ov d}\Lambda_{1\,\ov e\ov f}\,F^{\un c\ov f\ov e}+\tfrac{1}{2}D_{\un c}D_{\un d}\Lambda_{1}{}^{\ov d}{}_{\ov e}\,F^{\un d\ov e}{}_{\ov f}\,F^{\un c\ov f\ov c}\nonumber\\
&\qquad\quad -\tfrac{1}{2}D_{\un c}\Lambda_{1}{}^{\ov d}{}_{\ov e}\,D^{\un c}F_{\un d}{}^{\ov e}{}_{\ov f}\,F^{\un d\ov f\ov c}+\tfrac{1}{2}D_{\un c}\Lambda_{1}{}^{\ov d}{}_{\ov e}\,F_{\un d}{}^{\ov e}{}_{\ov f}\,D^{\un c}F^{\un d\ov f\ov c}\nonumber\\
&\qquad\quad +\tfrac{3}{2}D_{\un c}\Lambda_{1}{}^{\ov d}{}_{\ov e}\,D_{\un d}F^{\un c\ov e}{}_{\ov f}\,F^{\un d\ov f\ov c}-D_{\un c}\Lambda_{1}{}^{\ov d}{}_{\ov e}\,F_{\un d}{}^{\ov e}{}_{\ov f}\,D^{\un d}F^{\un c\ov f\ov c}\nonumber\\
&\qquad\quad +F_{\ov e\un c\un d}\,D^{\un d}D^{\ov e}\Lambda_{1}{}^{\ov d}{}_{\ov f}\,F^{\un c\ov f\ov c}-\tfrac{1}{2}F_{\un c}{}^{\ov d}{}_{\ov e}\,D_{\un d}D^{\un c}\Lambda_{1}{}^{\ov e}{}_{\ov f}\,F^{\un d\ov f\ov c}\nonumber\\
&\qquad\quad -\tfrac{1}{2}F_{\un c}{}^{\ov d}{}_{\ov e}\,D_{\un d}\Lambda_{1}{}^{\ov e}{}_{\ov f}\,D^{\un c}F^{\un d\ov f\ov c}-F_{\un c\un d\un e}\,D^{\un c}\Lambda_{1}{}^{\ov d}{}_{\ov e}\,F^{\un d\ov e}{}_{\ov f}\,F^{\un e\ov f\ov c}\big)\nonumber\\
&\quad-(1\leftrightarrow2)\Big]\,,\label{Lam3un}
\end{align}
}

\noindent where each derivative $D_{[\ov a}$, $D_{\ov b]}$, $D_{[\un a}$, $D_{\un b]}$ acts on everything inside the parentheses that follow it. With $\Delta^{(1)}$, $\Delta^{(2)}$, $\Delta^{(3)}$ of appendix \ref{app:gs3} and the brackets \eqref{LamS}--\eqref{xi3}, the closure \eqref{closure} reduces through order $b^{3}$ to the identities \eqref{ids}, as described in section \ref{sec:closure}.

\section{The cubic redefinition of the vielbein}
\label{app:viel3}

The cubic term of the redefinition \eqref{frake} of the inverse vielbein is
\begin{equation}
b^{3}\,e_{(3)}=-\tfrac12\,\chi^{(6)}-\tfrac18\big(\chi^{(2)}\chi^{(4)}+\chi^{(4)}\chi^{(2)}\big)-\tfrac1{16}\big(\chi^{(2)}\big)^{3}\,,
\end{equation}
with $\chi^{(2k)}_{ab}$ the terms of \eqref{blocks1} in the notation \eqref{flatdict} and the indices of the matrices contracted with $g_{ab}$. In terms of the connections \eqref{omegapm}, for which we write $\omega_{abc}\equiv\omega^{(-)}_{abc}$ and $\check\omega_{abc}\equiv\omega^{(+)}_{abc}$, it is the sum of the $464$ terms listed below plus the same terms with $a\leftrightarrow b$. The flat indices are raised and lowered with $g_{ab}$, each derivative $D_{a}=\bar e^{\mu}{}_{a}\partial_{\mu}$ acts on the object to its right, and the terms are grouped by the number of connections and of derivatives. No use has been made of the Bianchi identities or of the commutator of two derivatives, so the list is not minimal.

{\small
\paragraph*{Terms with 2 connections and 4 derivatives (1 term).}\nopagebreak
\begin{flushleft}\scriptsize
$-\tfrac{1}{64}D_{c}D_{d}\omega_{aef}\,D^{c}D^{d}\omega_{b}{}^{fe}\,$
\end{flushleft}

\paragraph*{Terms with 3 connections and 3 derivatives (17 terms).}\nopagebreak
\begin{flushleft}\scriptsize
$+\tfrac{1}{32}D_{c}\check\omega_{dea}\,\omega^{e}{}_{fg}\,D^{c}D^{d}\omega_{b}{}^{gf}\,$ $+\tfrac{1}{16}D_{c}\omega_{ade}\,D^{c}\omega_{fg}{}^{d}\,D_{b}\omega^{feg}\,$ $-\tfrac{1}{8}D_{c}\omega_{ade}\,D^{c}\omega_{fg}{}^{d}\,D^{f}\omega_{b}{}^{eg}\,$ $+\tfrac{1}{64}D_{c}\omega_{ade}\,D_{f}\omega_{g}{}^{ed}\,D_{b}\omega^{gcf}\,$ $-\tfrac{1}{32}D_{c}\omega_{ade}\,D_{f}\omega_{g}{}^{ed}\,D^{g}\omega_{b}{}^{cf}\,$ $-\tfrac{1}{32}D_{c}\omega_{ade}\,\omega_{f}{}^{e}{}_{g}\,D_{b}D^{c}\omega^{fgd}\,$ $+\tfrac{1}{16}D_{c}\omega_{ade}\,\omega_{f}{}^{e}{}_{g}\,D^{f}D^{c}\omega_{b}{}^{gd}\,$ $+\tfrac{1}{64}D_{c}\omega_{ade}\,\omega_{fg}{}^{c}\,D_{b}D^{g}\omega^{fed}\,$ $-\tfrac{1}{32}D_{c}\omega_{ade}\,\omega_{fg}{}^{c}\,D^{f}D^{g}\omega_{b}{}^{ed}\,$ $+\tfrac{1}{32}D_{c}\omega_{ade}\,\omega_{fg}{}^{d}\,D^{c}D_{b}\omega^{feg}\,$ $-\tfrac{1}{16}D_{c}\omega_{ade}\,\omega_{fg}{}^{d}\,D^{c}D^{f}\omega_{b}{}^{eg}\,$ $+\tfrac{1}{32}\check\omega_{cda}\,D_{e}\omega^{d}{}_{fg}\,D^{c}D^{e}\omega_{b}{}^{gf}\,$ $+\tfrac{1}{32}\check\omega_{cda}\,D_{e}\omega^{d}{}_{fg}\,D^{e}D^{c}\omega_{b}{}^{gf}\,$ $+\tfrac{1}{64}\omega_{acd}\,D^{c}\omega_{efg}\,D_{b}D^{d}\omega^{egf}\,$ $-\tfrac{1}{32}\omega_{acd}\,D^{c}\omega_{efg}\,D^{e}D^{d}\omega_{b}{}^{gf}\,$ $-\tfrac{1}{32}\omega_{acd}\,D_{e}\omega_{f}{}^{d}{}_{g}\,D_{b}D^{e}\omega^{fgc}\,$ $+\tfrac{1}{16}\omega_{acd}\,D_{e}\omega_{f}{}^{d}{}_{g}\,D^{f}D^{e}\omega_{b}{}^{gc}\,$
\end{flushleft}

\paragraph*{Terms with 4 connections and 2 derivatives (108 terms).}\nopagebreak
\begin{flushleft}\scriptsize
$\tfrac{1}{64}D_{a}\omega_{cde}\,\omega^{ce}{}_{f}\,\omega_{g}{}^{f}{}_{h}\,D_{b}\omega^{ghd}\,$ $-\tfrac{1}{16}D_{a}\omega_{cde}\,\omega^{ce}{}_{f}\,\omega_{g}{}^{f}{}_{h}\,D^{g}\omega_{b}{}^{hd}\,$ $-\tfrac{1}{64}D_{a}\omega_{cde}\,\omega^{c}{}_{f}{}^{d}\,\omega_{g}{}^{e}{}_{h}\,D_{b}\omega^{ghf}\,$ $+\tfrac{1}{16}D_{a}\omega_{cde}\,\omega^{c}{}_{f}{}^{d}\,\omega_{g}{}^{e}{}_{h}\,D^{g}\omega_{b}{}^{hf}\,$ $-\tfrac{1}{512}D_{a}\omega_{cde}\,\omega^{c}{}_{fg}\,\omega_{h}{}^{ed}\,D_{b}\omega^{hgf}\,$ $+\tfrac{1}{512}D_{a}\omega_{cde}\,\omega^{c}{}_{fg}\,\omega_{h}{}^{gf}\,D_{b}\omega^{hed}\,$ $-\tfrac{1}{64}D_{c}\check\omega_{dea}\,\omega^{e}{}_{fg}\,\omega_{h}{}^{gf}\,D^{c}\check\omega^{dh}{}_{b}\,$ $+\tfrac{1}{16}D_{c}\omega_{ade}\,\omega^{ce}{}_{f}\,\omega_{g}{}^{f}{}_{h}\,D^{g}\omega_{b}{}^{hd}\,$ $-\tfrac{1}{16}D_{c}\omega_{ade}\,\omega^{c}{}_{f}{}^{d}\,\omega_{g}{}^{e}{}_{h}\,D^{g}\omega_{b}{}^{hf}\,$ $+\tfrac{1}{128}D_{c}\omega_{ade}\,\omega^{c}{}_{fg}\,\omega_{h}{}^{ed}\,D_{b}\omega^{hgf}\,$ $-\tfrac{1}{128}D_{c}\omega_{ade}\,\omega^{c}{}_{fg}\,\omega_{h}{}^{ed}\,D^{h}\omega_{b}{}^{gf}\,$ $-\tfrac{1}{128}D_{c}\omega_{ade}\,\omega^{c}{}_{fg}\,\omega_{h}{}^{gf}\,D_{b}\omega^{hed}\,$ $+\tfrac{1}{128}D_{c}\omega_{ade}\,\omega^{c}{}_{fg}\,\omega_{h}{}^{gf}\,D^{h}\omega_{b}{}^{ed}\,$ $-\tfrac{1}{16}D_{c}\omega_{ade}\,\omega_{f}{}^{c}{}_{g}\,D^{g}\omega^{f}{}_{h}{}^{d}\,\omega_{b}{}^{eh}\,$ $+\tfrac{1}{64}D_{c}\omega_{ade}\,\omega_{f}{}^{c}{}_{g}\,\omega^{fg}{}_{h}\,D^{h}\omega_{b}{}^{ed}\,$ $-\tfrac{1}{64}D_{c}\omega_{ade}\,\omega_{f}{}^{ed}\,\check\omega_{g}{}^{f}{}_{h}\,D_{b}\omega^{hcg}\,$ $+\tfrac{1}{32}D_{c}\omega_{ade}\,\omega_{f}{}^{ed}\,\check\omega_{g}{}^{f}{}_{h}\,D^{h}\omega_{b}{}^{cg}\,$ $+\tfrac{1}{128}D_{c}\omega_{ade}\,\omega_{f}{}^{ed}\,\omega^{f}{}_{gh}\,D^{c}\omega_{b}{}^{hg}\,$ $+\tfrac{1}{16}D_{c}\omega_{ade}\,\omega_{f}{}^{e}{}_{g}\,D^{c}\omega^{fg}{}_{h}\,\omega_{b}{}^{hd}\,$ $-\tfrac{3}{16}D_{c}\omega_{ade}\,\omega_{f}{}^{e}{}_{g}\,D^{c}\omega^{f}{}_{h}{}^{d}\,\omega_{b}{}^{gh}\,$ $+\tfrac{1}{12}D_{c}\omega_{ade}\,\omega_{f}{}^{e}{}_{g}\,D^{c}\omega_{h}{}^{gd}\,\check\omega_{b}{}^{hf}\,$ $+\tfrac{1}{12}D_{c}\omega_{ade}\,\omega_{f}{}^{e}{}_{g}\,D^{c}\omega_{h}{}^{gd}\,\check\omega^{f}{}_{b}{}^{h}\,$ $+\tfrac{1}{12}D_{c}\omega_{ade}\,\omega_{f}{}^{e}{}_{g}\,D^{c}\omega_{h}{}^{gd}\,\check\omega^{hf}{}_{b}\,$ $+\tfrac{1}{24}D_{c}\omega_{ade}\,\omega_{f}{}^{e}{}_{g}\,D^{c}\omega_{h}{}^{gd}\,\omega_{b}{}^{hf}\,$ $+\tfrac{1}{24}D_{c}\omega_{ade}\,\omega_{f}{}^{e}{}_{g}\,D^{c}\omega_{h}{}^{gd}\,\omega^{f}{}_{b}{}^{h}\,$ $+\tfrac{1}{24}D_{c}\omega_{ade}\,\omega_{f}{}^{e}{}_{g}\,D^{c}\omega_{h}{}^{gd}\,\omega^{hf}{}_{b}\,$ $-\tfrac{1}{16}D_{c}\omega_{ade}\,\omega_{f}{}^{e}{}_{g}\,\check\omega^{cf}{}_{h}\,D^{h}\omega_{b}{}^{gd}\,$ $+\tfrac{1}{16}D_{c}\omega_{ade}\,\omega_{f}{}^{e}{}_{g}\,\omega^{fg}{}_{h}\,D^{c}\omega_{b}{}^{hd}\,$ $-\tfrac{1}{16}D_{c}\omega_{ade}\,\omega_{f}{}^{e}{}_{g}\,\omega^{f}{}_{h}{}^{d}\,D^{c}\omega_{b}{}^{gh}\,$ $+\tfrac{1}{32}D_{c}\omega_{ade}\,\omega_{f}{}^{e}{}_{g}\,\omega_{h}{}^{gd}\,D_{b}\check\omega^{chf}\,$ $+\tfrac{1}{48}D_{c}\omega_{ade}\,\omega_{f}{}^{e}{}_{g}\,\omega_{h}{}^{gd}\,D^{c}\check\omega_{b}{}^{hf}\,$ $+\tfrac{1}{24}D_{c}\omega_{ade}\,\omega_{f}{}^{e}{}_{g}\,\omega_{h}{}^{gd}\,D^{c}\check\omega^{hf}{}_{b}\,$ $+\tfrac{1}{96}D_{c}\omega_{ade}\,\omega_{f}{}^{e}{}_{g}\,\omega_{h}{}^{gd}\,D^{c}\omega_{b}{}^{hf}\,$ $+\tfrac{1}{48}D_{c}\omega_{ade}\,\omega_{f}{}^{e}{}_{g}\,\omega_{h}{}^{gd}\,D^{c}\omega^{hf}{}_{b}\,$ $-\tfrac{1}{16}D_{c}\omega_{ade}\,\omega_{f}{}^{e}{}_{g}\,\omega_{h}{}^{gd}\,D^{f}\check\omega^{ch}{}_{b}\,$ $+\tfrac{1}{32}D_{c}\omega_{ade}\,\omega_{fg}{}^{c}\,D^{f}\omega_{h}{}^{ed}\,\check\omega^{gh}{}_{b}\,$ $+\tfrac{1}{48}D_{c}\omega_{ade}\,\omega_{fg}{}^{c}\,D^{g}\omega_{h}{}^{ed}\,\check\omega_{b}{}^{fh}\,$ $+\tfrac{1}{48}D_{c}\omega_{ade}\,\omega_{fg}{}^{c}\,D^{g}\omega_{h}{}^{ed}\,\check\omega^{fh}{}_{b}\,$ $+\tfrac{1}{48}D_{c}\omega_{ade}\,\omega_{fg}{}^{c}\,D^{g}\omega_{h}{}^{ed}\,\check\omega^{h}{}_{b}{}^{f}\,$ $+\tfrac{1}{96}D_{c}\omega_{ade}\,\omega_{fg}{}^{c}\,D^{g}\omega_{h}{}^{ed}\,\omega_{b}{}^{fh}\,$ $+\tfrac{1}{96}D_{c}\omega_{ade}\,\omega_{fg}{}^{c}\,D^{g}\omega_{h}{}^{ed}\,\omega^{fh}{}_{b}\,$ $+\tfrac{1}{96}D_{c}\omega_{ade}\,\omega_{fg}{}^{c}\,D^{g}\omega_{h}{}^{ed}\,\omega^{h}{}_{b}{}^{f}\,$ $-\tfrac{1}{64}D_{c}\omega_{ade}\,\omega_{fg}{}^{c}\,\check\omega^{g}{}_{h}{}^{f}\,D_{b}\omega^{hed}\,$ $+\tfrac{1}{16}D_{c}\omega_{ade}\,\omega_{fg}{}^{c}\,\omega^{f}{}_{h}{}^{d}\,D^{g}\omega_{b}{}^{eh}\,$ $-\tfrac{1}{64}D_{c}\omega_{ade}\,\omega_{fg}{}^{c}\,\omega_{h}{}^{ed}\,D_{b}\check\omega^{ghf}\,$ $+\tfrac{1}{32}D_{c}\omega_{ade}\,\omega_{fg}{}^{c}\,\omega_{h}{}^{ed}\,D^{f}\check\omega^{gh}{}_{b}\,$ $+\tfrac{1}{8}D_{c}\omega_{ade}\,\omega_{fgh}\,D^{c}\omega^{feg}\,\omega_{b}{}^{hd}\,$ $-\tfrac{1}{32}\check\omega_{cda}\,D_{e}\omega^{d}{}_{fg}\,D^{c}\omega_{h}{}^{gf}\,\check\omega^{eh}{}_{b}\,$ $-\tfrac{1}{32}\check\omega_{cda}\,D_{e}\omega^{d}{}_{fg}\,D^{e}\omega_{h}{}^{gf}\,\check\omega^{ch}{}_{b}\,$ $-\tfrac{1}{16}\check\omega_{cda}\,\omega^{d}{}_{ef}\,D^{c}\omega_{gh}{}^{e}\,D_{b}\omega^{gfh}\,$ $+\tfrac{1}{8}\check\omega_{cda}\,\omega^{d}{}_{ef}\,D^{c}\omega_{gh}{}^{e}\,D^{g}\omega_{b}{}^{fh}\,$ $-\tfrac{1}{64}\check\omega_{cda}\,\omega^{d}{}_{ef}\,D_{g}\omega_{h}{}^{fe}\,D_{b}\omega^{hcg}\,$ $+\tfrac{1}{32}\check\omega_{cda}\,\omega^{d}{}_{ef}\,D_{g}\omega_{h}{}^{fe}\,D^{h}\omega_{b}{}^{cg}\,$ $+\tfrac{1}{32}\check\omega_{cda}\,\omega^{d}{}_{ef}\,\omega_{g}{}^{f}{}_{h}\,D_{b}D^{c}\omega^{ghe}\,$ $-\tfrac{1}{16}\check\omega_{cda}\,\omega^{d}{}_{ef}\,\omega_{g}{}^{f}{}_{h}\,D^{g}D^{c}\omega_{b}{}^{he}\,$ $-\tfrac{1}{32}\check\omega_{cda}\,\omega^{d}{}_{ef}\,\omega_{gh}{}^{e}\,D^{c}D_{b}\omega^{gfh}\,$ $+\tfrac{1}{16}\check\omega_{cda}\,\omega^{d}{}_{ef}\,\omega_{gh}{}^{e}\,D^{c}D^{g}\omega_{b}{}^{fh}\,$ $-\tfrac{1}{64}\check\omega_{cda}\,\omega_{ef}{}^{c}\,\omega^{d}{}_{gh}\,D_{b}D^{f}\omega^{ehg}\,$ $+\tfrac{1}{32}\check\omega_{cda}\,\omega_{ef}{}^{c}\,\omega^{d}{}_{gh}\,D^{e}D^{f}\omega_{b}{}^{hg}\,$ $-\tfrac{1}{32}\check\omega_{cda}\,\omega_{efg}\,D^{d}\omega^{e}{}_{h}{}^{f}\,D^{c}\omega_{b}{}^{gh}\,$ $+\tfrac{1}{8}\check\omega_{cda}\,\omega_{efg}\,D^{e}\omega^{d}{}_{h}{}^{f}\,D^{c}\omega_{b}{}^{gh}\,$ $-\tfrac{1}{32}\check\omega_{cda}\,\omega_{efg}\,D_{h}\omega^{dgf}\,D^{c}\check\omega^{he}{}_{b}\,$ $-\tfrac{1}{32}\check\omega_{cda}\,\omega_{efg}\,D_{h}\omega^{dgf}\,D^{h}\check\omega^{ce}{}_{b}\,$ $-\tfrac{1}{32}\check\omega_{cda}\,\omega_{efg}\,\check\omega_{h}{}^{ed}\,D^{c}D^{h}\omega_{b}{}^{gf}\,$ $+\tfrac{1}{16}\omega_{acd}\,D^{d}\omega_{efg}\,D^{c}\omega^{eg}{}_{h}\,\omega_{b}{}^{hf}\,$ $+\tfrac{1}{96}\omega_{acd}\,D^{d}\omega_{efg}\,D^{c}\omega_{h}{}^{gf}\,\check\omega_{b}{}^{he}\,$ $+\tfrac{1}{48}\omega_{acd}\,D^{d}\omega_{efg}\,D^{c}\omega_{h}{}^{gf}\,\check\omega^{he}{}_{b}\,$ $+\tfrac{1}{192}\omega_{acd}\,D^{d}\omega_{efg}\,D^{c}\omega_{h}{}^{gf}\,\omega_{b}{}^{he}\,$ $+\tfrac{1}{96}\omega_{acd}\,D^{d}\omega_{efg}\,D^{c}\omega_{h}{}^{gf}\,\omega^{he}{}_{b}\,$ $+\tfrac{1}{64}\omega_{acd}\,D^{d}\omega_{efg}\,D_{h}\omega^{egf}\,\omega_{b}{}^{hc}\,$ $-\tfrac{1}{32}\omega_{acd}\,D_{e}\omega_{f}{}^{d}{}_{g}\,D^{e}\omega^{f}{}_{h}{}^{c}\,\omega_{b}{}^{gh}\,$ $-\tfrac{1}{48}\omega_{acd}\,D_{e}\omega_{f}{}^{d}{}_{g}\,D^{e}\omega_{h}{}^{gc}\,\check\omega_{b}{}^{fh}\,$ $-\tfrac{1}{24}\omega_{acd}\,D_{e}\omega_{f}{}^{d}{}_{g}\,D^{e}\omega_{h}{}^{gc}\,\check\omega^{fh}{}_{b}\,$ $-\tfrac{1}{96}\omega_{acd}\,D_{e}\omega_{f}{}^{d}{}_{g}\,D^{e}\omega_{h}{}^{gc}\,\omega_{b}{}^{fh}\,$ $-\tfrac{1}{48}\omega_{acd}\,D_{e}\omega_{f}{}^{d}{}_{g}\,D^{e}\omega_{h}{}^{gc}\,\omega^{fh}{}_{b}\,$ $-\tfrac{1}{16}\omega_{acd}\,D_{e}\omega_{f}{}^{d}{}_{g}\,D^{f}\omega_{h}{}^{gc}\,\check\omega^{eh}{}_{b}\,$ $+\tfrac{1}{32}\omega_{acd}\,D_{e}\omega_{fgh}\,D^{c}\omega^{ehg}\,\check\omega^{df}{}_{b}\,$ $+\tfrac{1}{32}\omega_{acd}\,D_{e}\omega_{fgh}\,D^{e}\omega^{fhc}\,\omega_{b}{}^{dg}\,$ $-\tfrac{1}{64}\omega_{acd}\,\check\omega^{d}{}_{ef}\,D^{c}\omega^{f}{}_{gh}\,D_{b}\omega^{ehg}\,$ $+\tfrac{1}{32}\omega_{acd}\,\check\omega_{efg}\,D^{e}\omega^{gd}{}_{h}\,D_{b}\omega^{fhc}\,$ $+\tfrac{3}{256}\omega_{acd}\,\omega_{e}{}^{dc}\,D_{f}\omega^{e}{}_{gh}\,D^{f}\omega_{b}{}^{hg}\,$ $-\tfrac{1}{16}\omega_{acd}\,\omega_{e}{}^{d}{}_{f}\,D^{c}\omega^{e}{}_{gh}\,D^{f}\omega_{b}{}^{hg}\,$ $+\tfrac{5}{64}\omega_{acd}\,\omega_{e}{}^{d}{}_{f}\,D^{e}\omega_{g}{}^{f}{}_{h}\,D_{b}\omega^{ghc}\,$ $-\tfrac{1}{8}\omega_{acd}\,\omega_{e}{}^{d}{}_{f}\,D^{e}\omega_{g}{}^{f}{}_{h}\,D^{g}\omega_{b}{}^{hc}\,$ $-\tfrac{3}{64}\omega_{acd}\,\omega_{e}{}^{d}{}_{f}\,D^{e}\omega_{gh}{}^{c}\,D_{b}\omega^{gfh}\,$ $+\tfrac{1}{16}\omega_{acd}\,\omega_{e}{}^{d}{}_{f}\,D^{e}\omega_{gh}{}^{c}\,D^{g}\omega_{b}{}^{fh}\,$ $+\tfrac{1}{32}\omega_{acd}\,\omega_{e}{}^{d}{}_{f}\,D^{f}\omega^{e}{}_{gh}\,D^{c}\omega_{b}{}^{hg}\,$ $-\tfrac{3}{64}\omega_{acd}\,\omega_{e}{}^{d}{}_{f}\,D_{g}\omega^{ef}{}_{h}\,D_{b}\omega^{ghc}\,$ $+\tfrac{1}{32}\omega_{acd}\,\omega_{e}{}^{d}{}_{f}\,D_{g}\omega^{e}{}_{h}{}^{c}\,D_{b}\omega^{gfh}\,$ $+\tfrac{1}{32}\omega_{acd}\,\omega_{e}{}^{d}{}_{f}\,\check\omega_{g}{}^{e}{}_{h}\,D_{b}D^{g}\omega^{hfc}\,$ $-\tfrac{1}{16}\omega_{acd}\,\omega_{e}{}^{d}{}_{f}\,\check\omega_{g}{}^{e}{}_{h}\,D^{h}D^{g}\omega_{b}{}^{fc}\,$ $-\tfrac{1}{64}\omega_{acd}\,\omega_{e}{}^{d}{}_{f}\,\omega_{g}{}^{f}{}_{h}\,D_{b}D^{e}\omega^{ghc}\,$ $+\tfrac{1}{32}\omega_{acd}\,\omega_{e}{}^{d}{}_{f}\,\omega_{g}{}^{f}{}_{h}\,D_{b}D^{g}\omega^{ehc}\,$ $+\tfrac{1}{32}\omega_{acd}\,\omega_{e}{}^{d}{}_{f}\,\omega_{g}{}^{f}{}_{h}\,D^{e}D_{b}\omega^{ghc}\,$ $-\tfrac{1}{16}\omega_{acd}\,\omega_{e}{}^{d}{}_{f}\,\omega_{g}{}^{f}{}_{h}\,D^{e}D^{g}\omega_{b}{}^{hc}\,$ $-\tfrac{1}{64}\omega_{acd}\,\omega_{e}{}^{d}{}_{f}\,\omega_{gh}{}^{c}\,D_{b}D^{g}\omega^{efh}\,$ $-\tfrac{1}{32}\omega_{acd}\,\omega_{e}{}^{d}{}_{f}\,\omega_{gh}{}^{c}\,D^{e}D_{b}\omega^{gfh}\,$ $+\tfrac{1}{16}\omega_{acd}\,\omega_{e}{}^{d}{}_{f}\,\omega_{gh}{}^{c}\,D^{e}D^{g}\omega_{b}{}^{fh}\,$ $+\tfrac{1}{32}\omega_{acd}\,\omega_{ef}{}^{c}\,D_{g}\omega_{h}{}^{df}\,D_{b}\check\omega^{geh}\,$ $-\tfrac{1}{16}\omega_{acd}\,\omega_{ef}{}^{c}\,D_{g}\omega_{h}{}^{df}\,D^{h}\check\omega^{ge}{}_{b}\,$ $-\tfrac{1}{64}\omega_{acd}\,\omega_{efg}\,D^{c}\omega_{h}{}^{gf}\,D_{b}\check\omega^{deh}\,$ $+\tfrac{1}{32}\omega_{acd}\,\omega_{efg}\,D^{c}\omega_{h}{}^{gf}\,D^{h}\check\omega^{de}{}_{b}\,$ $-\tfrac{1}{16}\omega_{acd}\,\omega_{efg}\,D^{d}\omega^{eg}{}_{h}\,D^{c}\omega_{b}{}^{hf}\,$ $-\tfrac{1}{32}\omega_{acd}\,\omega_{efg}\,D^{e}\omega_{h}{}^{df}\,D_{b}\omega^{hgc}\,$ $+\tfrac{1}{16}\omega_{acd}\,\omega_{efg}\,D^{e}\omega_{h}{}^{df}\,D^{h}\omega_{b}{}^{gc}\,$ $+\tfrac{1}{64}\omega_{acd}\,\omega_{efg}\,D_{h}\omega^{edf}\,D_{b}\omega^{hgc}\,$ $-\tfrac{1}{64}\omega_{acd}\,\omega_{efg}\,\check\omega^{ce}{}_{h}\,D_{b}D^{d}\omega^{hgf}\,$ $+\tfrac{1}{32}\omega_{acd}\,\omega_{efg}\,\check\omega^{ce}{}_{h}\,D^{h}D^{d}\omega_{b}{}^{gf}\,$
\end{flushleft}

\paragraph*{Terms with 5 connections and 1 derivative (182 terms).}\nopagebreak
\begin{flushleft}\scriptsize
$+\tfrac{1}{24}D_{a}\omega_{cde}\,\omega^{ce}{}_{f}\,\omega_{g}{}^{f}{}_{h}\,\omega_{i}{}^{hd}\,\check\omega_{b}{}^{gi}\,$ $+\tfrac{1}{24}D_{a}\omega_{cde}\,\omega^{ce}{}_{f}\,\omega_{g}{}^{f}{}_{h}\,\omega_{i}{}^{hd}\,\check\omega^{gi}{}_{b}\,$ $+\tfrac{1}{24}D_{a}\omega_{cde}\,\omega^{ce}{}_{f}\,\omega_{g}{}^{f}{}_{h}\,\omega_{i}{}^{hd}\,\check\omega^{i}{}_{b}{}^{g}\,$ $+\tfrac{1}{48}D_{a}\omega_{cde}\,\omega^{ce}{}_{f}\,\omega_{g}{}^{f}{}_{h}\,\omega_{i}{}^{hd}\,\omega_{b}{}^{gi}\,$ $+\tfrac{1}{48}D_{a}\omega_{cde}\,\omega^{ce}{}_{f}\,\omega_{g}{}^{f}{}_{h}\,\omega_{i}{}^{hd}\,\omega^{gi}{}_{b}\,$ $+\tfrac{1}{48}D_{a}\omega_{cde}\,\omega^{ce}{}_{f}\,\omega_{g}{}^{f}{}_{h}\,\omega_{i}{}^{hd}\,\omega^{i}{}_{b}{}^{g}\,$ $-\tfrac{1}{12}D_{c}\omega_{ade}\,\omega^{ce}{}_{f}\,\omega_{g}{}^{f}{}_{h}\,\omega_{i}{}^{hd}\,\check\omega_{b}{}^{gi}\,$ $-\tfrac{1}{12}D_{c}\omega_{ade}\,\omega^{ce}{}_{f}\,\omega_{g}{}^{f}{}_{h}\,\omega_{i}{}^{hd}\,\check\omega^{gi}{}_{b}\,$ $-\tfrac{1}{12}D_{c}\omega_{ade}\,\omega^{ce}{}_{f}\,\omega_{g}{}^{f}{}_{h}\,\omega_{i}{}^{hd}\,\check\omega^{i}{}_{b}{}^{g}\,$ $-\tfrac{1}{24}D_{c}\omega_{ade}\,\omega^{ce}{}_{f}\,\omega_{g}{}^{f}{}_{h}\,\omega_{i}{}^{hd}\,\omega_{b}{}^{gi}\,$ $-\tfrac{1}{24}D_{c}\omega_{ade}\,\omega^{ce}{}_{f}\,\omega_{g}{}^{f}{}_{h}\,\omega_{i}{}^{hd}\,\omega^{gi}{}_{b}\,$ $-\tfrac{1}{24}D_{c}\omega_{ade}\,\omega^{ce}{}_{f}\,\omega_{g}{}^{f}{}_{h}\,\omega_{i}{}^{hd}\,\omega^{i}{}_{b}{}^{g}\,$ $+\tfrac{1}{16}D_{c}\omega_{ade}\,\omega_{f}{}^{c}{}_{g}\,\omega_{hi}{}^{d}\,\check\omega^{ghf}\,\omega_{b}{}^{ei}\,$ $+\tfrac{1}{24}D_{c}\omega_{ade}\,\omega_{f}{}^{e}{}_{g}\,\omega_{h}{}^{gd}\,\check\omega^{cf}{}_{i}\,\check\omega_{b}{}^{ih}\,$ $+\tfrac{1}{24}D_{c}\omega_{ade}\,\omega_{f}{}^{e}{}_{g}\,\omega_{h}{}^{gd}\,\check\omega^{cf}{}_{i}\,\check\omega^{h}{}_{b}{}^{i}\,$ $+\tfrac{1}{24}D_{c}\omega_{ade}\,\omega_{f}{}^{e}{}_{g}\,\omega_{h}{}^{gd}\,\check\omega^{cf}{}_{i}\,\check\omega^{ih}{}_{b}\,$ $+\tfrac{1}{48}D_{c}\omega_{ade}\,\omega_{f}{}^{e}{}_{g}\,\omega_{h}{}^{gd}\,\check\omega^{cf}{}_{i}\,\omega_{b}{}^{ih}\,$ $+\tfrac{1}{48}D_{c}\omega_{ade}\,\omega_{f}{}^{e}{}_{g}\,\omega_{h}{}^{gd}\,\check\omega^{cf}{}_{i}\,\omega^{h}{}_{b}{}^{i}\,$ $+\tfrac{1}{48}D_{c}\omega_{ade}\,\omega_{f}{}^{e}{}_{g}\,\omega_{h}{}^{gd}\,\check\omega^{cf}{}_{i}\,\omega^{ih}{}_{b}\,$ $-\tfrac{1}{48}D_{c}\omega_{ade}\,\omega_{fg}{}^{c}\,\omega_{h}{}^{ed}\,\check\omega^{gh}{}_{i}\,\check\omega_{b}{}^{fi}\,$ $-\tfrac{1}{48}D_{c}\omega_{ade}\,\omega_{fg}{}^{c}\,\omega_{h}{}^{ed}\,\check\omega^{gh}{}_{i}\,\check\omega^{fi}{}_{b}\,$ $-\tfrac{1}{48}D_{c}\omega_{ade}\,\omega_{fg}{}^{c}\,\omega_{h}{}^{ed}\,\check\omega^{gh}{}_{i}\,\check\omega^{i}{}_{b}{}^{f}\,$ $-\tfrac{1}{96}D_{c}\omega_{ade}\,\omega_{fg}{}^{c}\,\omega_{h}{}^{ed}\,\check\omega^{gh}{}_{i}\,\omega_{b}{}^{fi}\,$ $-\tfrac{1}{96}D_{c}\omega_{ade}\,\omega_{fg}{}^{c}\,\omega_{h}{}^{ed}\,\check\omega^{gh}{}_{i}\,\omega^{fi}{}_{b}\,$ $-\tfrac{1}{96}D_{c}\omega_{ade}\,\omega_{fg}{}^{c}\,\omega_{h}{}^{ed}\,\check\omega^{gh}{}_{i}\,\omega^{i}{}_{b}{}^{f}\,$ $-\tfrac{1}{192}\check\omega_{acd}\,\omega^{c}{}_{ef}\,\omega^{d}{}_{gh}\,\omega_{i}{}^{hg}\,D_{b}\omega^{ife}\,$ $+\tfrac{1}{96}\check\omega_{acd}\,\omega^{c}{}_{ef}\,\omega^{d}{}_{gh}\,\omega_{i}{}^{hg}\,D^{i}\omega_{b}{}^{fe}\,$ $-\tfrac{1}{192}\check\omega_{cad}\,\omega^{d}{}_{ef}\,\omega^{c}{}_{gh}\,\omega_{i}{}^{hg}\,D_{b}\omega^{ife}\,$ $+\tfrac{1}{96}\check\omega_{cad}\,\omega^{d}{}_{ef}\,\omega^{c}{}_{gh}\,\omega_{i}{}^{hg}\,D^{i}\omega_{b}{}^{fe}\,$ $-\tfrac{1}{192}\check\omega_{cda}\,\omega^{c}{}_{ef}\,\omega^{d}{}_{gh}\,\omega_{i}{}^{hg}\,D_{b}\omega^{ife}\,$ $+\tfrac{1}{96}\check\omega_{cda}\,\omega^{c}{}_{ef}\,\omega^{d}{}_{gh}\,\omega_{i}{}^{hg}\,D^{i}\omega_{b}{}^{fe}\,$ $-\tfrac{1}{96}\check\omega_{cda}\,\omega^{d}{}_{ef}\,\omega^{e}{}_{gh}\,\omega^{f}{}_{i}{}^{g}\,D^{c}\omega_{b}{}^{hi}\,$ $+\tfrac{1}{64}\check\omega_{cda}\,\omega^{d}{}_{ef}\,\omega_{g}{}^{fe}\,\check\omega_{h}{}^{g}{}_{i}\,D_{b}\omega^{ich}\,$ $-\tfrac{1}{32}\check\omega_{cda}\,\omega^{d}{}_{ef}\,\omega_{g}{}^{fe}\,\check\omega_{h}{}^{g}{}_{i}\,D^{i}\omega_{b}{}^{ch}\,$ $-\tfrac{1}{64}\check\omega_{cda}\,\omega^{d}{}_{ef}\,\omega_{g}{}^{fe}\,\omega^{g}{}_{hi}\,D^{c}\omega_{b}{}^{ih}\,$ $-\tfrac{7}{96}\check\omega_{cda}\,\omega^{d}{}_{ef}\,\omega_{g}{}^{f}{}_{h}\,D^{c}\omega^{gh}{}_{i}\,\omega_{b}{}^{ie}\,$ $+\tfrac{3}{16}\check\omega_{cda}\,\omega^{d}{}_{ef}\,\omega_{g}{}^{f}{}_{h}\,D^{c}\omega^{g}{}_{i}{}^{e}\,\omega_{b}{}^{hi}\,$ $-\tfrac{1}{12}\check\omega_{cda}\,\omega^{d}{}_{ef}\,\omega_{g}{}^{f}{}_{h}\,D^{c}\omega_{i}{}^{he}\,\check\omega_{b}{}^{ig}\,$ $-\tfrac{1}{12}\check\omega_{cda}\,\omega^{d}{}_{ef}\,\omega_{g}{}^{f}{}_{h}\,D^{c}\omega_{i}{}^{he}\,\check\omega^{g}{}_{b}{}^{i}\,$ $-\tfrac{1}{12}\check\omega_{cda}\,\omega^{d}{}_{ef}\,\omega_{g}{}^{f}{}_{h}\,D^{c}\omega_{i}{}^{he}\,\check\omega^{ig}{}_{b}\,$ $-\tfrac{1}{24}\check\omega_{cda}\,\omega^{d}{}_{ef}\,\omega_{g}{}^{f}{}_{h}\,D^{c}\omega_{i}{}^{he}\,\omega_{b}{}^{ig}\,$ $-\tfrac{1}{24}\check\omega_{cda}\,\omega^{d}{}_{ef}\,\omega_{g}{}^{f}{}_{h}\,D^{c}\omega_{i}{}^{he}\,\omega^{g}{}_{b}{}^{i}\,$ $-\tfrac{1}{24}\check\omega_{cda}\,\omega^{d}{}_{ef}\,\omega_{g}{}^{f}{}_{h}\,D^{c}\omega_{i}{}^{he}\,\omega^{ig}{}_{b}\,$ $+\tfrac{1}{16}\check\omega_{cda}\,\omega^{d}{}_{ef}\,\omega_{g}{}^{f}{}_{h}\,\check\omega^{cg}{}_{i}\,D^{i}\omega_{b}{}^{he}\,$ $-\tfrac{1}{8}\check\omega_{cda}\,\omega^{d}{}_{ef}\,\omega_{g}{}^{f}{}_{h}\,\omega^{gh}{}_{i}\,D^{c}\omega_{b}{}^{ie}\,$ $+\tfrac{1}{8}\check\omega_{cda}\,\omega^{d}{}_{ef}\,\omega_{g}{}^{f}{}_{h}\,\omega^{g}{}_{i}{}^{e}\,D^{c}\omega_{b}{}^{hi}\,$ $-\tfrac{1}{32}\check\omega_{cda}\,\omega^{d}{}_{ef}\,\omega_{g}{}^{f}{}_{h}\,\omega_{i}{}^{he}\,D_{b}\check\omega^{cig}\,$ $-\tfrac{1}{48}\check\omega_{cda}\,\omega^{d}{}_{ef}\,\omega_{g}{}^{f}{}_{h}\,\omega_{i}{}^{he}\,D^{c}\check\omega_{b}{}^{ig}\,$ $-\tfrac{1}{24}\check\omega_{cda}\,\omega^{d}{}_{ef}\,\omega_{g}{}^{f}{}_{h}\,\omega_{i}{}^{he}\,D^{c}\check\omega^{ig}{}_{b}\,$ $-\tfrac{1}{96}\check\omega_{cda}\,\omega^{d}{}_{ef}\,\omega_{g}{}^{f}{}_{h}\,\omega_{i}{}^{he}\,D^{c}\omega_{b}{}^{ig}\,$ $-\tfrac{1}{48}\check\omega_{cda}\,\omega^{d}{}_{ef}\,\omega_{g}{}^{f}{}_{h}\,\omega_{i}{}^{he}\,D^{c}\omega^{ig}{}_{b}\,$ $+\tfrac{1}{16}\check\omega_{cda}\,\omega^{d}{}_{ef}\,\omega_{g}{}^{f}{}_{h}\,\omega_{i}{}^{he}\,D^{g}\check\omega^{ci}{}_{b}\,$ $-\tfrac{1}{8}\check\omega_{cda}\,\omega^{d}{}_{ef}\,\omega_{gh}{}^{e}\,D^{g}\omega_{i}{}^{fh}\,\check\omega^{ci}{}_{b}\,$ $+\tfrac{1}{32}\check\omega_{cda}\,\omega^{d}{}_{ef}\,\omega_{gh}{}^{e}\,D_{i}\omega^{gfh}\,\check\omega^{ci}{}_{b}\,$ $-\tfrac{11}{96}\check\omega_{cda}\,\omega^{d}{}_{ef}\,\omega_{ghi}\,D^{c}\omega^{gfh}\,\omega_{b}{}^{ie}\,$ $+\tfrac{1}{16}\check\omega_{cda}\,\omega_{e}{}^{c}{}_{f}\,\omega^{d}{}_{gh}\,D^{f}\omega^{e}{}_{i}{}^{g}\,\omega_{b}{}^{hi}\,$ $-\tfrac{1}{32}\check\omega_{cda}\,\omega_{e}{}^{c}{}_{f}\,\omega^{ef}{}_{g}\,\omega^{d}{}_{hi}\,D^{g}\omega_{b}{}^{ih}\,$ $-\tfrac{1}{32}\check\omega_{cda}\,\omega_{ef}{}^{c}\,\omega^{d}{}_{gh}\,D^{e}\omega_{i}{}^{hg}\,\check\omega^{fi}{}_{b}\,$ $-\tfrac{1}{48}\check\omega_{cda}\,\omega_{ef}{}^{c}\,\omega^{d}{}_{gh}\,D^{f}\omega_{i}{}^{hg}\,\check\omega_{b}{}^{ei}\,$ $-\tfrac{1}{48}\check\omega_{cda}\,\omega_{ef}{}^{c}\,\omega^{d}{}_{gh}\,D^{f}\omega_{i}{}^{hg}\,\check\omega^{ei}{}_{b}\,$ $-\tfrac{1}{48}\check\omega_{cda}\,\omega_{ef}{}^{c}\,\omega^{d}{}_{gh}\,D^{f}\omega_{i}{}^{hg}\,\check\omega^{i}{}_{b}{}^{e}\,$ $-\tfrac{1}{96}\check\omega_{cda}\,\omega_{ef}{}^{c}\,\omega^{d}{}_{gh}\,D^{f}\omega_{i}{}^{hg}\,\omega_{b}{}^{ei}\,$ $-\tfrac{1}{96}\check\omega_{cda}\,\omega_{ef}{}^{c}\,\omega^{d}{}_{gh}\,D^{f}\omega_{i}{}^{hg}\,\omega^{ei}{}_{b}\,$ $-\tfrac{1}{96}\check\omega_{cda}\,\omega_{ef}{}^{c}\,\omega^{d}{}_{gh}\,D^{f}\omega_{i}{}^{hg}\,\omega^{i}{}_{b}{}^{e}\,$ $+\tfrac{1}{64}\check\omega_{cda}\,\omega_{ef}{}^{c}\,\omega^{d}{}_{gh}\,\check\omega^{f}{}_{i}{}^{e}\,D_{b}\omega^{ihg}\,$ $-\tfrac{1}{8}\check\omega_{cda}\,\omega_{ef}{}^{c}\,\omega^{d}{}_{gh}\,\omega^{e}{}_{i}{}^{g}\,D^{f}\omega_{b}{}^{hi}\,$ $+\tfrac{1}{64}\check\omega_{cda}\,\omega_{ef}{}^{c}\,\omega^{d}{}_{gh}\,\omega_{i}{}^{hg}\,D_{b}\check\omega^{fie}\,$ $-\tfrac{1}{32}\check\omega_{cda}\,\omega_{ef}{}^{c}\,\omega^{d}{}_{gh}\,\omega_{i}{}^{hg}\,D^{e}\check\omega^{fi}{}_{b}\,$ $-\tfrac{1}{48}\check\omega_{cda}\,\omega_{ef}{}^{d}\,\omega^{e}{}_{gh}\,\omega^{f}{}_{i}{}^{g}\,D^{c}\omega_{b}{}^{hi}\,$ $+\tfrac{1}{32}\check\omega_{cda}\,\omega_{efg}\,\check\omega_{h}{}^{ed}\,D^{c}\omega_{i}{}^{gf}\,\check\omega^{hi}{}_{b}\,$ $+\tfrac{1}{32}\check\omega_{cda}\,\omega_{efg}\,\check\omega_{h}{}^{ed}\,D^{h}\omega_{i}{}^{gf}\,\check\omega^{ci}{}_{b}\,$ $+\tfrac{1}{32}\check\omega_{cda}\,\omega_{efg}\,\omega_{h}{}^{gf}\,\check\omega_{i}{}^{ed}\,D^{c}\check\omega^{ih}{}_{b}\,$ $-\tfrac{1}{48}\check\omega_{cda}\,\omega_{efg}\,\omega_{hi}{}^{f}\,\check\omega^{deh}\,D^{c}\omega_{b}{}^{gi}\,$ $-\tfrac{1}{24}\check\omega_{cda}\,\omega_{efg}\,\omega_{hi}{}^{f}\,\check\omega^{ehd}\,D^{c}\omega_{b}{}^{gi}\,$ $-\tfrac{1}{384}\omega_{acd}\,\omega^{c}{}_{ef}\,\omega^{d}{}_{gh}\,\omega_{i}{}^{hg}\,D_{b}\omega^{ife}\,$ $+\tfrac{1}{192}\omega_{acd}\,\omega^{c}{}_{ef}\,\omega^{d}{}_{gh}\,\omega_{i}{}^{hg}\,D^{i}\omega_{b}{}^{fe}\,$ $+\tfrac{3}{128}\omega_{acd}\,\omega_{e}{}^{dc}\,\omega_{fgh}\,D^{f}\omega^{e}{}_{i}{}^{g}\,\omega_{b}{}^{hi}\,$ $-\tfrac{3}{256}\omega_{acd}\,\omega_{e}{}^{dc}\,\omega_{fgh}\,D_{i}\omega^{ehg}\,\check\omega^{if}{}_{b}\,$ $-\tfrac{3}{256}\omega_{acd}\,\omega_{e}{}^{dc}\,\omega_{fgh}\,\check\omega_{i}{}^{fe}\,D^{i}\omega_{b}{}^{hg}\,$ $-\tfrac{3}{256}\omega_{acd}\,\omega_{e}{}^{dc}\,\omega_{fgh}\,\omega^{eh}{}_{i}\,D_{b}\omega^{fig}\,$ $+\tfrac{3}{128}\omega_{acd}\,\omega_{e}{}^{dc}\,\omega_{fgh}\,\omega^{eh}{}_{i}\,D^{f}\omega_{b}{}^{ig}\,$ $+\tfrac{1}{16}\omega_{acd}\,\omega_{e}{}^{d}{}_{f}\,\check\omega_{g}{}^{e}{}_{h}\,D^{h}\omega_{i}{}^{fc}\,\check\omega^{gi}{}_{b}\,$ $-\tfrac{1}{32}\omega_{acd}\,\omega_{e}{}^{d}{}_{f}\,\check\omega_{ghi}\,\check\omega^{gei}\,D_{b}\omega^{hfc}\,$ $-\tfrac{1}{16}\omega_{acd}\,\omega_{e}{}^{d}{}_{f}\,\omega^{e}{}_{gh}\,\omega_{i}{}^{hc}\,D^{i}\omega_{b}{}^{fg}\,$ $-\tfrac{1}{32}\omega_{acd}\,\omega_{e}{}^{d}{}_{f}\,\omega_{g}{}^{fc}\,\check\omega_{h}{}^{e}{}_{i}\,D_{b}\check\omega^{hgi}\,$ $+\tfrac{1}{16}\omega_{acd}\,\omega_{e}{}^{d}{}_{f}\,\omega_{g}{}^{fc}\,\check\omega_{h}{}^{e}{}_{i}\,D^{i}\check\omega^{hg}{}_{b}\,$ $-\tfrac{3}{256}\omega_{acd}\,\omega_{e}{}^{d}{}_{f}\,\omega_{g}{}^{fc}\,\omega^{e}{}_{hi}\,D_{b}\omega^{gih}\,$ $-\tfrac{1}{32}\omega_{acd}\,\omega_{e}{}^{d}{}_{f}\,\omega_{g}{}^{fc}\,\omega^{g}{}_{hi}\,D^{e}\omega_{b}{}^{ih}\,$ $-\tfrac{1}{24}\omega_{acd}\,\omega_{e}{}^{d}{}_{f}\,\omega_{g}{}^{f}{}_{h}\,D^{e}\omega_{i}{}^{hc}\,\check\omega_{b}{}^{ig}\,$ $-\tfrac{1}{24}\omega_{acd}\,\omega_{e}{}^{d}{}_{f}\,\omega_{g}{}^{f}{}_{h}\,D^{e}\omega_{i}{}^{hc}\,\check\omega^{g}{}_{b}{}^{i}\,$ $-\tfrac{1}{24}\omega_{acd}\,\omega_{e}{}^{d}{}_{f}\,\omega_{g}{}^{f}{}_{h}\,D^{e}\omega_{i}{}^{hc}\,\check\omega^{ig}{}_{b}\,$ $-\tfrac{1}{48}\omega_{acd}\,\omega_{e}{}^{d}{}_{f}\,\omega_{g}{}^{f}{}_{h}\,D^{e}\omega_{i}{}^{hc}\,\omega_{b}{}^{ig}\,$ $-\tfrac{1}{48}\omega_{acd}\,\omega_{e}{}^{d}{}_{f}\,\omega_{g}{}^{f}{}_{h}\,D^{e}\omega_{i}{}^{hc}\,\omega^{g}{}_{b}{}^{i}\,$ $-\tfrac{1}{48}\omega_{acd}\,\omega_{e}{}^{d}{}_{f}\,\omega_{g}{}^{f}{}_{h}\,D^{e}\omega_{i}{}^{hc}\,\omega^{ig}{}_{b}\,$ $+\tfrac{1}{24}\omega_{acd}\,\omega_{e}{}^{d}{}_{f}\,\omega_{g}{}^{f}{}_{h}\,\check\omega^{e}{}_{i}{}^{g}\,D_{b}\omega^{ihc}\,$ $-\tfrac{1}{24}\omega_{acd}\,\omega_{e}{}^{d}{}_{f}\,\omega_{g}{}^{f}{}_{h}\,\check\omega^{e}{}_{i}{}^{g}\,D^{i}\omega_{b}{}^{hc}\,$ $+\tfrac{1}{24}\omega_{acd}\,\omega_{e}{}^{d}{}_{f}\,\omega_{g}{}^{f}{}_{h}\,\check\omega^{ge}{}_{i}\,D_{b}\omega^{ihc}\,$ $-\tfrac{1}{24}\omega_{acd}\,\omega_{e}{}^{d}{}_{f}\,\omega_{g}{}^{f}{}_{h}\,\check\omega^{ge}{}_{i}\,D^{i}\omega_{b}{}^{hc}\,$ $+\tfrac{1}{24}\omega_{acd}\,\omega_{e}{}^{d}{}_{f}\,\omega_{g}{}^{f}{}_{h}\,\check\omega_{i}{}^{ge}\,D_{b}\omega^{ihc}\,$ $-\tfrac{1}{24}\omega_{acd}\,\omega_{e}{}^{d}{}_{f}\,\omega_{g}{}^{f}{}_{h}\,\check\omega_{i}{}^{ge}\,D^{i}\omega_{b}{}^{hc}\,$ $-\tfrac{1}{24}\omega_{acd}\,\omega_{e}{}^{d}{}_{f}\,\omega_{g}{}^{f}{}_{h}\,\omega_{i}{}^{hc}\,D^{e}\check\omega_{b}{}^{ig}\,$ $-\tfrac{1}{24}\omega_{acd}\,\omega_{e}{}^{d}{}_{f}\,\omega_{g}{}^{f}{}_{h}\,\omega_{i}{}^{hc}\,D^{e}\check\omega^{g}{}_{b}{}^{i}\,$ $-\tfrac{1}{24}\omega_{acd}\,\omega_{e}{}^{d}{}_{f}\,\omega_{g}{}^{f}{}_{h}\,\omega_{i}{}^{hc}\,D^{e}\check\omega^{ig}{}_{b}\,$ $-\tfrac{1}{48}\omega_{acd}\,\omega_{e}{}^{d}{}_{f}\,\omega_{g}{}^{f}{}_{h}\,\omega_{i}{}^{hc}\,D^{e}\omega_{b}{}^{ig}\,$ $-\tfrac{1}{48}\omega_{acd}\,\omega_{e}{}^{d}{}_{f}\,\omega_{g}{}^{f}{}_{h}\,\omega_{i}{}^{hc}\,D^{e}\omega^{g}{}_{b}{}^{i}\,$ $-\tfrac{1}{48}\omega_{acd}\,\omega_{e}{}^{d}{}_{f}\,\omega_{g}{}^{f}{}_{h}\,\omega_{i}{}^{hc}\,D^{e}\omega^{ig}{}_{b}\,$ $+\tfrac{1}{12}\omega_{acd}\,\omega_{e}{}^{d}{}_{f}\,\omega_{gh}{}^{c}\,D^{e}\omega_{i}{}^{fh}\,\check\omega_{b}{}^{ig}\,$ $+\tfrac{1}{12}\omega_{acd}\,\omega_{e}{}^{d}{}_{f}\,\omega_{gh}{}^{c}\,D^{e}\omega_{i}{}^{fh}\,\check\omega^{g}{}_{b}{}^{i}\,$ $+\tfrac{1}{12}\omega_{acd}\,\omega_{e}{}^{d}{}_{f}\,\omega_{gh}{}^{c}\,D^{e}\omega_{i}{}^{fh}\,\check\omega^{ig}{}_{b}\,$ $+\tfrac{1}{24}\omega_{acd}\,\omega_{e}{}^{d}{}_{f}\,\omega_{gh}{}^{c}\,D^{e}\omega_{i}{}^{fh}\,\omega_{b}{}^{ig}\,$ $+\tfrac{1}{24}\omega_{acd}\,\omega_{e}{}^{d}{}_{f}\,\omega_{gh}{}^{c}\,D^{e}\omega_{i}{}^{fh}\,\omega^{g}{}_{b}{}^{i}\,$ $+\tfrac{1}{24}\omega_{acd}\,\omega_{e}{}^{d}{}_{f}\,\omega_{gh}{}^{c}\,D^{e}\omega_{i}{}^{fh}\,\omega^{ig}{}_{b}\,$ $-\tfrac{1}{48}\omega_{acd}\,\omega_{e}{}^{d}{}_{f}\,\omega_{gh}{}^{c}\,D_{i}\omega^{efh}\,\check\omega_{b}{}^{ig}\,$ $-\tfrac{1}{48}\omega_{acd}\,\omega_{e}{}^{d}{}_{f}\,\omega_{gh}{}^{c}\,D_{i}\omega^{efh}\,\check\omega^{g}{}_{b}{}^{i}\,$ $-\tfrac{1}{96}\omega_{acd}\,\omega_{e}{}^{d}{}_{f}\,\omega_{gh}{}^{c}\,D_{i}\omega^{efh}\,\omega_{b}{}^{ig}\,$ $-\tfrac{1}{96}\omega_{acd}\,\omega_{e}{}^{d}{}_{f}\,\omega_{gh}{}^{c}\,D_{i}\omega^{efh}\,\omega^{g}{}_{b}{}^{i}\,$ $-\tfrac{1}{96}\omega_{acd}\,\omega_{e}{}^{d}{}_{f}\,\omega_{gh}{}^{c}\,D_{i}\omega^{efh}\,\omega^{ig}{}_{b}\,$ $+\tfrac{1}{16}\omega_{acd}\,\omega_{e}{}^{d}{}_{f}\,\omega_{ghi}\,D^{c}\omega^{eih}\,\check\omega^{fg}{}_{b}\,$ $-\tfrac{1}{32}\omega_{acd}\,\omega_{e}{}^{d}{}_{f}\,\omega_{ghi}\,D^{f}\omega^{eih}\,\check\omega^{cg}{}_{b}\,$ $+\tfrac{1}{16}\omega_{acd}\,\omega_{e}{}^{d}{}_{f}\,\omega_{ghi}\,\check\omega^{cge}\,D^{f}\omega_{b}{}^{ih}\,$ $-\tfrac{1}{32}\omega_{acd}\,\omega_{e}{}^{d}{}_{f}\,\omega_{ghi}\,\check\omega^{fge}\,D^{c}\omega_{b}{}^{ih}\,$ $+\tfrac{3}{32}\omega_{acd}\,\omega_{e}{}^{d}{}_{f}\,\omega_{ghi}\,\omega^{eic}\,D_{b}\omega^{gfh}\,$ $-\tfrac{3}{16}\omega_{acd}\,\omega_{e}{}^{d}{}_{f}\,\omega_{ghi}\,\omega^{eic}\,D^{g}\omega_{b}{}^{fh}\,$ $+\tfrac{5}{256}\omega_{acd}\,\omega_{e}{}^{d}{}_{f}\,\omega_{ghi}\,\omega^{eih}\,D_{b}\omega^{gfc}\,$ $+\tfrac{3}{64}\omega_{acd}\,\omega_{e}{}^{d}{}_{f}\,\omega_{ghi}\,\omega^{gic}\,D_{b}\omega^{efh}\,$ $-\tfrac{1}{8}\omega_{acd}\,\omega_{e}{}^{d}{}_{f}\,\omega_{ghi}\,\omega^{gic}\,D^{e}\omega_{b}{}^{fh}\,$ $+\tfrac{1}{16}\omega_{acd}\,\omega_{ef}{}^{c}\,\check\omega_{g}{}^{e}{}_{h}\,D^{g}\omega^{hd}{}_{i}\,\omega_{b}{}^{if}\,$ $-\tfrac{1}{16}\omega_{acd}\,\omega_{ef}{}^{c}\,\check\omega_{g}{}^{e}{}_{h}\,D^{g}\omega^{h}{}_{i}{}^{f}\,\omega_{b}{}^{di}\,$ $+\tfrac{1}{24}\omega_{acd}\,\omega_{ef}{}^{c}\,\check\omega_{g}{}^{e}{}_{h}\,D^{g}\omega_{i}{}^{df}\,\check\omega_{b}{}^{ih}\,$ $+\tfrac{1}{24}\omega_{acd}\,\omega_{ef}{}^{c}\,\check\omega_{g}{}^{e}{}_{h}\,D^{g}\omega_{i}{}^{df}\,\check\omega^{h}{}_{b}{}^{i}\,$ $+\tfrac{1}{24}\omega_{acd}\,\omega_{ef}{}^{c}\,\check\omega_{g}{}^{e}{}_{h}\,D^{g}\omega_{i}{}^{df}\,\check\omega^{ih}{}_{b}\,$ $+\tfrac{1}{48}\omega_{acd}\,\omega_{ef}{}^{c}\,\check\omega_{g}{}^{e}{}_{h}\,D^{g}\omega_{i}{}^{df}\,\omega_{b}{}^{ih}\,$ $+\tfrac{1}{48}\omega_{acd}\,\omega_{ef}{}^{c}\,\check\omega_{g}{}^{e}{}_{h}\,D^{g}\omega_{i}{}^{df}\,\omega^{h}{}_{b}{}^{i}\,$ $+\tfrac{1}{48}\omega_{acd}\,\omega_{ef}{}^{c}\,\check\omega_{g}{}^{e}{}_{h}\,D^{g}\omega_{i}{}^{df}\,\omega^{ih}{}_{b}\,$ $+\tfrac{1}{32}\omega_{acd}\,\omega_{ef}{}^{c}\,\omega^{e}{}_{gh}\,\omega_{i}{}^{hg}\,D^{i}\omega_{b}{}^{df}\,$ $-\tfrac{3}{256}\omega_{acd}\,\omega_{ef}{}^{c}\,\omega_{ghi}\,D^{g}\omega^{edf}\,\omega_{b}{}^{ih}\,$ $-\tfrac{1}{32}\omega_{acd}\,\omega_{efg}\,\check\omega^{ce}{}_{h}\,D^{h}\omega_{i}{}^{gf}\,\check\omega^{di}{}_{b}\,$ $-\tfrac{1}{8}\omega_{acd}\,\omega_{efg}\,\check\omega^{de}{}_{h}\,D^{c}\omega^{hg}{}_{i}\,\omega_{b}{}^{if}\,$ $-\tfrac{1}{48}\omega_{acd}\,\omega_{efg}\,\check\omega^{de}{}_{h}\,D^{c}\omega_{i}{}^{gf}\,\check\omega_{b}{}^{ih}\,$ $-\tfrac{1}{48}\omega_{acd}\,\omega_{efg}\,\check\omega^{de}{}_{h}\,D^{c}\omega_{i}{}^{gf}\,\check\omega^{h}{}_{b}{}^{i}\,$ $-\tfrac{1}{48}\omega_{acd}\,\omega_{efg}\,\check\omega^{de}{}_{h}\,D^{c}\omega_{i}{}^{gf}\,\check\omega^{ih}{}_{b}\,$ $-\tfrac{1}{96}\omega_{acd}\,\omega_{efg}\,\check\omega^{de}{}_{h}\,D^{c}\omega_{i}{}^{gf}\,\omega_{b}{}^{ih}\,$ $-\tfrac{1}{96}\omega_{acd}\,\omega_{efg}\,\check\omega^{de}{}_{h}\,D^{c}\omega_{i}{}^{gf}\,\omega^{h}{}_{b}{}^{i}\,$ $-\tfrac{1}{96}\omega_{acd}\,\omega_{efg}\,\check\omega^{de}{}_{h}\,D^{c}\omega_{i}{}^{gf}\,\omega^{ih}{}_{b}\,$ $-\tfrac{1}{32}\omega_{acd}\,\omega_{efg}\,\check\omega^{de}{}_{h}\,D_{i}\omega^{hgf}\,\omega_{b}{}^{ic}\,$ $+\tfrac{1}{64}\omega_{acd}\,\omega_{efg}\,\check\omega^{d}{}_{hi}\,\check\omega^{cei}\,D_{b}\omega^{hgf}\,$ $+\tfrac{1}{48}\omega_{acd}\,\omega_{efg}\,\omega^{ed}{}_{h}\,\omega^{gh}{}_{i}\,D_{b}\omega^{fic}\,$ $-\tfrac{1}{48}\omega_{acd}\,\omega_{efg}\,\omega^{ed}{}_{h}\,\omega^{gh}{}_{i}\,D^{f}\omega_{b}{}^{ic}\,$ $-\tfrac{1}{32}\omega_{acd}\,\omega_{efg}\,\omega^{eg}{}_{h}\,\omega_{i}{}^{hc}\,D_{b}\omega^{idf}\,$ $+\tfrac{1}{16}\omega_{acd}\,\omega_{efg}\,\omega^{eg}{}_{h}\,\omega_{i}{}^{hc}\,D^{i}\omega_{b}{}^{df}\,$ $+\tfrac{1}{48}\omega_{acd}\,\omega_{efg}\,\omega^{fd}{}_{h}\,\omega^{eh}{}_{i}\,D_{b}\omega^{gic}\,$ $-\tfrac{1}{48}\omega_{acd}\,\omega_{efg}\,\omega^{fd}{}_{h}\,\omega^{eh}{}_{i}\,D^{g}\omega_{b}{}^{ic}\,$ $+\tfrac{1}{48}\omega_{acd}\,\omega_{efg}\,\omega^{gd}{}_{h}\,\omega^{fh}{}_{i}\,D_{b}\omega^{eic}\,$ $-\tfrac{1}{48}\omega_{acd}\,\omega_{efg}\,\omega^{gd}{}_{h}\,\omega^{fh}{}_{i}\,D^{e}\omega_{b}{}^{ic}\,$ $+\tfrac{1}{16}\omega_{acd}\,\omega_{efg}\,\omega_{h}{}^{gc}\,D^{e}\omega^{hd}{}_{i}\,\omega_{b}{}^{if}\,$ $-\tfrac{1}{24}\omega_{acd}\,\omega_{efg}\,\omega_{h}{}^{gc}\,D^{e}\omega_{i}{}^{df}\,\check\omega_{b}{}^{ih}\,$ $-\tfrac{1}{24}\omega_{acd}\,\omega_{efg}\,\omega_{h}{}^{gc}\,D^{e}\omega_{i}{}^{df}\,\check\omega^{h}{}_{b}{}^{i}\,$ $-\tfrac{1}{24}\omega_{acd}\,\omega_{efg}\,\omega_{h}{}^{gc}\,D^{e}\omega_{i}{}^{df}\,\check\omega^{ih}{}_{b}\,$ $-\tfrac{1}{48}\omega_{acd}\,\omega_{efg}\,\omega_{h}{}^{gc}\,D^{e}\omega_{i}{}^{df}\,\omega_{b}{}^{ih}\,$ $-\tfrac{1}{48}\omega_{acd}\,\omega_{efg}\,\omega_{h}{}^{gc}\,D^{e}\omega_{i}{}^{df}\,\omega^{h}{}_{b}{}^{i}\,$ $-\tfrac{1}{48}\omega_{acd}\,\omega_{efg}\,\omega_{h}{}^{gc}\,D^{e}\omega_{i}{}^{df}\,\omega^{ih}{}_{b}\,$ $+\tfrac{1}{48}\omega_{acd}\,\omega_{efg}\,\omega_{h}{}^{gc}\,D_{i}\omega^{edf}\,\check\omega_{b}{}^{ih}\,$ $+\tfrac{1}{48}\omega_{acd}\,\omega_{efg}\,\omega_{h}{}^{gc}\,D_{i}\omega^{edf}\,\check\omega^{h}{}_{b}{}^{i}\,$ $+\tfrac{1}{96}\omega_{acd}\,\omega_{efg}\,\omega_{h}{}^{gc}\,D_{i}\omega^{edf}\,\omega_{b}{}^{ih}\,$ $+\tfrac{1}{96}\omega_{acd}\,\omega_{efg}\,\omega_{h}{}^{gc}\,D_{i}\omega^{edf}\,\omega^{h}{}_{b}{}^{i}\,$ $+\tfrac{1}{96}\omega_{acd}\,\omega_{efg}\,\omega_{h}{}^{gc}\,D_{i}\omega^{edf}\,\omega^{ih}{}_{b}\,$ $+\tfrac{1}{64}\omega_{acd}\,\omega_{efg}\,\omega_{h}{}^{gf}\,\check\omega^{ch}{}_{i}\,D_{b}\check\omega^{dei}\,$ $-\tfrac{1}{32}\omega_{acd}\,\omega_{efg}\,\omega_{h}{}^{gf}\,\check\omega^{ch}{}_{i}\,D^{i}\check\omega^{de}{}_{b}\,$ $+\tfrac{1}{16}\omega_{acd}\,\omega_{efg}\,\omega_{h}{}^{g}{}_{i}\,D^{d}\omega^{hif}\,\check\omega^{ce}{}_{b}\,$ $+\tfrac{1}{16}\omega_{acd}\,\omega_{efg}\,\omega_{h}{}^{g}{}_{i}\,D^{e}\omega^{hdf}\,\omega_{b}{}^{ic}\,$ $+\tfrac{1}{16}\omega_{acd}\,\omega_{efg}\,\omega_{h}{}^{g}{}_{i}\,\omega^{eic}\,D_{b}\omega^{hdf}\,$ $-\tfrac{1}{16}\omega_{acd}\,\omega_{efg}\,\omega_{h}{}^{g}{}_{i}\,\omega^{eic}\,D^{h}\omega_{b}{}^{df}\,$ $-\tfrac{5}{64}\omega_{acd}\,\omega_{efg}\,\omega_{h}{}^{g}{}_{i}\,\omega^{hic}\,D_{b}\omega^{edf}\,$ $+\tfrac{1}{8}\omega_{acd}\,\omega_{efg}\,\omega_{h}{}^{g}{}_{i}\,\omega^{hic}\,D^{e}\omega_{b}{}^{df}\,$ $-\tfrac{3}{16}\omega_{acd}\,\omega_{efg}\,\omega_{hi}{}^{c}\,D^{e}\omega^{hdf}\,\omega_{b}{}^{gi}\,$ $-\tfrac{1}{8}\omega_{acd}\,\omega_{efg}\,\omega_{hi}{}^{c}\,D^{e}\omega^{hgi}\,\omega_{b}{}^{df}\,$ $+\tfrac{1}{16}\omega_{acd}\,\omega_{efg}\,\omega_{hi}{}^{c}\,D^{h}\omega^{edf}\,\omega_{b}{}^{gi}\,$ $+\tfrac{1}{16}\omega_{acd}\,\omega_{efg}\,\omega_{hi}{}^{f}\,\check\omega^{deh}\,D^{c}\omega_{b}{}^{gi}\,$ $-\tfrac{1}{384}\omega_{cad}\,\omega^{d}{}_{ef}\,\omega^{c}{}_{gh}\,\omega_{i}{}^{hg}\,D_{b}\omega^{ife}\,$ $+\tfrac{1}{192}\omega_{cad}\,\omega^{d}{}_{ef}\,\omega^{c}{}_{gh}\,\omega_{i}{}^{hg}\,D^{i}\omega_{b}{}^{fe}\,$ $-\tfrac{1}{384}\omega_{cda}\,\omega^{c}{}_{ef}\,\omega^{d}{}_{gh}\,\omega_{i}{}^{hg}\,D_{b}\omega^{ife}\,$ $+\tfrac{1}{192}\omega_{cda}\,\omega^{c}{}_{ef}\,\omega^{d}{}_{gh}\,\omega_{i}{}^{hg}\,D^{i}\omega_{b}{}^{fe}\,$
\end{flushleft}

\paragraph*{Terms with 6 connections and 0 derivatives (156 terms).}\nopagebreak
\begin{flushleft}\scriptsize
$-\tfrac{1}{576}\check\omega_{acd}\,\omega^{c}{}_{ef}\,\omega_{g}{}^{fe}\,\omega^{d}{}_{hi}\,\omega_{j}{}^{ih}\,\check\omega_{b}{}^{jg}\,$ $-\tfrac{1}{144}\check\omega_{acd}\,\omega^{c}{}_{ef}\,\omega_{g}{}^{fe}\,\omega^{d}{}_{hi}\,\omega_{j}{}^{ih}\,\check\omega^{jg}{}_{b}\,$ $-\tfrac{1}{576}\check\omega_{acd}\,\omega^{c}{}_{ef}\,\omega_{g}{}^{fe}\,\omega^{d}{}_{hi}\,\omega_{j}{}^{ih}\,\omega_{b}{}^{jg}\,$ $-\tfrac{1}{288}\check\omega_{acd}\,\omega^{c}{}_{ef}\,\omega_{g}{}^{fe}\,\omega^{d}{}_{hi}\,\omega_{j}{}^{ih}\,\omega^{jg}{}_{b}\,$ $+\tfrac{1}{72}\check\omega_{acd}\,\omega^{c}{}_{ef}\,\omega_{g}{}^{f}{}_{h}\,\omega_{i}{}^{h}{}_{j}\,\omega^{dje}\,\check\omega_{b}{}^{gi}\,$ $+\tfrac{1}{36}\check\omega_{cad}\,\omega^{d}{}_{ef}\,\omega_{g}{}^{f}{}_{h}\,\omega_{i}{}^{h}{}_{j}\,\omega^{cje}\,\check\omega^{gi}{}_{b}\,$ $-\tfrac{1}{288}\check\omega_{cda}\,\omega^{c}{}_{ef}\,\omega_{g}{}^{fe}\,\omega^{d}{}_{hi}\,\omega_{j}{}^{ih}\,\check\omega^{g}{}_{b}{}^{j}\,$ $-\tfrac{1}{288}\check\omega_{cda}\,\omega^{c}{}_{ef}\,\omega_{g}{}^{fe}\,\omega^{d}{}_{hi}\,\omega_{j}{}^{ih}\,\check\omega^{jg}{}_{b}\,$ $-\tfrac{1}{288}\check\omega_{cda}\,\omega^{c}{}_{ef}\,\omega_{g}{}^{fe}\,\omega^{d}{}_{hi}\,\omega_{j}{}^{ih}\,\omega_{b}{}^{jg}\,$ $-\tfrac{1}{288}\check\omega_{cda}\,\omega^{c}{}_{ef}\,\omega_{g}{}^{fe}\,\omega^{d}{}_{hi}\,\omega_{j}{}^{ih}\,\omega^{g}{}_{b}{}^{j}\,$ $-\tfrac{1}{288}\check\omega_{cda}\,\omega^{c}{}_{ef}\,\omega_{g}{}^{fe}\,\omega^{d}{}_{hi}\,\omega_{j}{}^{ih}\,\omega^{jg}{}_{b}\,$ $+\tfrac{1}{18}\check\omega_{cda}\,\omega^{c}{}_{ef}\,\omega_{g}{}^{f}{}_{h}\,\omega_{i}{}^{h}{}_{j}\,\omega^{dje}\,\check\omega_{b}{}^{gi}\,$ $+\tfrac{1}{36}\check\omega_{cda}\,\omega^{c}{}_{ef}\,\omega_{g}{}^{f}{}_{h}\,\omega_{i}{}^{h}{}_{j}\,\omega^{dje}\,\check\omega^{gi}{}_{b}\,$ $+\tfrac{3}{256}\check\omega_{cda}\,\omega^{d}{}_{ef}\,\omega_{g}{}^{fe}\,\omega_{hij}\,\check\omega^{cgh}\,\omega_{b}{}^{ji}\,$ $+\tfrac{1}{128}\check\omega_{cda}\,\omega^{d}{}_{ef}\,\omega_{g}{}^{fe}\,\omega_{hij}\,\omega^{gji}\,\check\omega^{ch}{}_{b}\,$ $+\tfrac{1}{16}\check\omega_{cda}\,\omega^{d}{}_{ef}\,\omega_{g}{}^{f}{}_{h}\,\omega^{gh}{}_{i}\,\omega_{j}{}^{ie}\,\check\omega^{cj}{}_{b}\,$ $-\tfrac{1}{24}\check\omega_{cda}\,\omega^{d}{}_{ef}\,\omega_{g}{}^{f}{}_{h}\,\omega_{i}{}^{he}\,\check\omega^{cg}{}_{j}\,\check\omega_{b}{}^{ji}\,$ $-\tfrac{1}{24}\check\omega_{cda}\,\omega^{d}{}_{ef}\,\omega_{g}{}^{f}{}_{h}\,\omega_{i}{}^{he}\,\check\omega^{cg}{}_{j}\,\check\omega^{i}{}_{b}{}^{j}\,$ $-\tfrac{1}{24}\check\omega_{cda}\,\omega^{d}{}_{ef}\,\omega_{g}{}^{f}{}_{h}\,\omega_{i}{}^{he}\,\check\omega^{cg}{}_{j}\,\check\omega^{ji}{}_{b}\,$ $-\tfrac{1}{48}\check\omega_{cda}\,\omega^{d}{}_{ef}\,\omega_{g}{}^{f}{}_{h}\,\omega_{i}{}^{he}\,\check\omega^{cg}{}_{j}\,\omega_{b}{}^{ji}\,$ $-\tfrac{1}{48}\check\omega_{cda}\,\omega^{d}{}_{ef}\,\omega_{g}{}^{f}{}_{h}\,\omega_{i}{}^{he}\,\check\omega^{cg}{}_{j}\,\omega^{i}{}_{b}{}^{j}\,$ $-\tfrac{1}{48}\check\omega_{cda}\,\omega^{d}{}_{ef}\,\omega_{g}{}^{f}{}_{h}\,\omega_{i}{}^{he}\,\check\omega^{cg}{}_{j}\,\omega^{ji}{}_{b}\,$ $+\tfrac{1}{24}\check\omega_{cda}\,\omega^{d}{}_{ef}\,\omega_{g}{}^{f}{}_{h}\,\omega_{i}{}^{he}\,\check\omega^{ig}{}_{j}\,\check\omega^{cj}{}_{b}\,$ $+\tfrac{1}{48}\check\omega_{cda}\,\omega^{d}{}_{ef}\,\omega_{g}{}^{f}{}_{h}\,\omega_{i}{}^{he}\,\check\omega_{j}{}^{ig}\,\check\omega^{cj}{}_{b}\,$ $-\tfrac{1}{16}\check\omega_{cda}\,\omega^{d}{}_{ef}\,\omega_{g}{}^{f}{}_{h}\,\omega_{i}{}^{h}{}_{j}\,\omega^{gje}\,\check\omega^{ci}{}_{b}\,$ $-\tfrac{1}{16}\check\omega_{cda}\,\omega_{e}{}^{c}{}_{f}\,\omega^{d}{}_{gh}\,\omega_{ij}{}^{g}\,\check\omega^{fie}\,\omega_{b}{}^{hj}\,$ $+\tfrac{1}{64}\check\omega_{cda}\,\omega_{e}{}^{c}{}_{f}\,\omega^{ef}{}_{g}\,\omega^{d}{}_{hi}\,\omega_{j}{}^{ih}\,\check\omega^{gj}{}_{b}\,$ $+\tfrac{1}{48}\check\omega_{cda}\,\omega_{ef}{}^{c}\,\omega^{d}{}_{gh}\,\omega_{i}{}^{hg}\,\check\omega^{fi}{}_{j}\,\check\omega_{b}{}^{ej}\,$ $+\tfrac{1}{48}\check\omega_{cda}\,\omega_{ef}{}^{c}\,\omega^{d}{}_{gh}\,\omega_{i}{}^{hg}\,\check\omega^{fi}{}_{j}\,\check\omega^{ej}{}_{b}\,$ $+\tfrac{1}{48}\check\omega_{cda}\,\omega_{ef}{}^{c}\,\omega^{d}{}_{gh}\,\omega_{i}{}^{hg}\,\check\omega^{fi}{}_{j}\,\check\omega^{j}{}_{b}{}^{e}\,$ $+\tfrac{1}{96}\check\omega_{cda}\,\omega_{ef}{}^{c}\,\omega^{d}{}_{gh}\,\omega_{i}{}^{hg}\,\check\omega^{fi}{}_{j}\,\omega_{b}{}^{ej}\,$ $+\tfrac{1}{96}\check\omega_{cda}\,\omega_{ef}{}^{c}\,\omega^{d}{}_{gh}\,\omega_{i}{}^{hg}\,\check\omega^{fi}{}_{j}\,\omega^{ej}{}_{b}\,$ $+\tfrac{1}{96}\check\omega_{cda}\,\omega_{ef}{}^{c}\,\omega^{d}{}_{gh}\,\omega_{i}{}^{hg}\,\check\omega^{fi}{}_{j}\,\omega^{j}{}_{b}{}^{e}\,$ $+\tfrac{1}{16}\check\omega_{cda}\,\omega_{ef}{}^{c}\,\omega^{d}{}_{gh}\,\omega_{i}{}^{h}{}_{j}\,\omega^{ejg}\,\check\omega^{fi}{}_{b}\,$ $+\tfrac{1}{48}\check\omega_{cda}\,\omega_{efg}\,\omega^{d}{}_{hi}\,\omega^{fi}{}_{j}\,\omega^{ejh}\,\check\omega^{cg}{}_{b}\,$ $+\tfrac{1}{96}\check\omega_{cda}\,\omega_{efg}\,\omega^{d}{}_{hi}\,\omega^{gi}{}_{j}\,\omega^{fjh}\,\check\omega^{ce}{}_{b}\,$ $-\tfrac{1}{64}\check\omega_{cda}\,\omega_{efg}\,\omega_{h}{}^{gf}\,\check\omega_{i}{}^{ed}\,\check\omega^{ih}{}_{j}\,\check\omega^{cj}{}_{b}\,$ $-\tfrac{1}{2304}\omega_{acd}\,\omega^{c}{}_{ef}\,\omega_{g}{}^{fe}\,\omega^{d}{}_{hi}\,\omega_{j}{}^{ih}\,\omega_{b}{}^{jg}\,$ $-\tfrac{1}{576}\omega_{acd}\,\omega^{c}{}_{ef}\,\omega_{g}{}^{fe}\,\omega^{d}{}_{hi}\,\omega_{j}{}^{ih}\,\omega^{jg}{}_{b}\,$ $+\tfrac{1}{72}\omega_{acd}\,\omega^{c}{}_{ef}\,\omega_{g}{}^{f}{}_{h}\,\omega_{i}{}^{h}{}_{j}\,\omega^{dje}\,\check\omega_{b}{}^{gi}\,$ $+\tfrac{1}{36}\omega_{acd}\,\omega^{c}{}_{ef}\,\omega_{g}{}^{f}{}_{h}\,\omega_{i}{}^{h}{}_{j}\,\omega^{dje}\,\check\omega^{gi}{}_{b}\,$ $+\tfrac{1}{288}\omega_{acd}\,\omega^{c}{}_{ef}\,\omega_{g}{}^{f}{}_{h}\,\omega_{i}{}^{h}{}_{j}\,\omega^{dje}\,\omega_{b}{}^{gi}\,$ $+\tfrac{3}{128}\omega_{acd}\,\omega_{e}{}^{dc}\,\omega_{fgh}\,\omega^{eh}{}_{i}\,\omega^{fi}{}_{j}\,\omega_{b}{}^{jg}\,$ $-\tfrac{1}{128}\omega_{acd}\,\omega_{e}{}^{dc}\,\omega_{fgh}\,\omega^{eh}{}_{i}\,\omega_{j}{}^{ig}\,\check\omega_{b}{}^{fj}\,$ $-\tfrac{1}{64}\omega_{acd}\,\omega_{e}{}^{dc}\,\omega_{fgh}\,\omega^{eh}{}_{i}\,\omega_{j}{}^{ig}\,\check\omega^{fj}{}_{b}\,$ $-\tfrac{1}{256}\omega_{acd}\,\omega_{e}{}^{dc}\,\omega_{fgh}\,\omega^{eh}{}_{i}\,\omega_{j}{}^{ig}\,\omega_{b}{}^{fj}\,$ $-\tfrac{1}{128}\omega_{acd}\,\omega_{e}{}^{dc}\,\omega_{fgh}\,\omega^{eh}{}_{i}\,\omega_{j}{}^{ig}\,\omega^{fj}{}_{b}\,$ $-\tfrac{3}{128}\omega_{acd}\,\omega_{e}{}^{dc}\,\omega_{fgh}\,\omega^{fh}{}_{i}\,\omega^{ei}{}_{j}\,\omega_{b}{}^{jg}\,$ $-\tfrac{5}{2048}\omega_{acd}\,\omega_{e}{}^{dc}\,\omega_{fgh}\,\omega^{f}{}_{ij}\,\omega^{eji}\,\omega_{b}{}^{hg}\,$ $-\tfrac{1}{32}\omega_{acd}\,\omega_{e}{}^{d}{}_{f}\,\omega^{ef}{}_{g}\,\omega_{hij}\,\omega^{hjc}\,\omega_{b}{}^{gi}\,$ $+\tfrac{3}{16}\omega_{acd}\,\omega_{e}{}^{d}{}_{f}\,\omega^{e}{}_{gh}\,\omega_{i}{}^{h}{}_{j}\,\omega^{ijc}\,\omega_{b}{}^{fg}\,$ $-\tfrac{1}{48}\omega_{acd}\,\omega_{e}{}^{d}{}_{f}\,\omega_{g}{}^{fc}\,\check\omega_{h}{}^{g}{}_{i}\,\check\omega^{he}{}_{j}\,\check\omega_{b}{}^{ji}\,$ $-\tfrac{1}{24}\omega_{acd}\,\omega_{e}{}^{d}{}_{f}\,\omega_{g}{}^{fc}\,\check\omega_{h}{}^{g}{}_{i}\,\check\omega^{he}{}_{j}\,\check\omega^{ji}{}_{b}\,$ $-\tfrac{1}{96}\omega_{acd}\,\omega_{e}{}^{d}{}_{f}\,\omega_{g}{}^{fc}\,\check\omega_{h}{}^{g}{}_{i}\,\check\omega^{he}{}_{j}\,\omega_{b}{}^{ji}\,$ $-\tfrac{1}{48}\omega_{acd}\,\omega_{e}{}^{d}{}_{f}\,\omega_{g}{}^{fc}\,\check\omega_{h}{}^{g}{}_{i}\,\check\omega^{he}{}_{j}\,\omega^{ji}{}_{b}\,$ $-\tfrac{1}{64}\omega_{acd}\,\omega_{e}{}^{d}{}_{f}\,\omega_{g}{}^{fc}\,\omega^{g}{}_{hi}\,\omega^{ei}{}_{j}\,\omega_{b}{}^{jh}\,$ $-\tfrac{1}{48}\omega_{acd}\,\omega_{e}{}^{d}{}_{f}\,\omega_{g}{}^{fc}\,\omega^{g}{}_{hi}\,\omega_{j}{}^{ih}\,\check\omega_{b}{}^{je}\,$ $-\tfrac{1}{48}\omega_{acd}\,\omega_{e}{}^{d}{}_{f}\,\omega_{g}{}^{fc}\,\omega^{g}{}_{hi}\,\omega_{j}{}^{ih}\,\check\omega^{e}{}_{b}{}^{j}\,$ $-\tfrac{1}{48}\omega_{acd}\,\omega_{e}{}^{d}{}_{f}\,\omega_{g}{}^{fc}\,\omega^{g}{}_{hi}\,\omega_{j}{}^{ih}\,\check\omega^{je}{}_{b}\,$ $-\tfrac{1}{96}\omega_{acd}\,\omega_{e}{}^{d}{}_{f}\,\omega_{g}{}^{fc}\,\omega^{g}{}_{hi}\,\omega_{j}{}^{ih}\,\omega_{b}{}^{je}\,$ $-\tfrac{1}{96}\omega_{acd}\,\omega_{e}{}^{d}{}_{f}\,\omega_{g}{}^{fc}\,\omega^{g}{}_{hi}\,\omega_{j}{}^{ih}\,\omega^{e}{}_{b}{}^{j}\,$ $-\tfrac{1}{96}\omega_{acd}\,\omega_{e}{}^{d}{}_{f}\,\omega_{g}{}^{fc}\,\omega^{g}{}_{hi}\,\omega_{j}{}^{ih}\,\omega^{je}{}_{b}\,$ $-\tfrac{1}{64}\omega_{acd}\,\omega_{e}{}^{d}{}_{f}\,\omega_{g}{}^{fc}\,\omega_{hij}\,\check\omega^{geh}\,\omega_{b}{}^{ji}\,$ $-\tfrac{1}{128}\omega_{acd}\,\omega_{e}{}^{d}{}_{f}\,\omega_{g}{}^{fc}\,\omega_{hij}\,\check\omega^{hge}\,\omega_{b}{}^{ji}\,$ $+\tfrac{1}{16}\omega_{acd}\,\omega_{e}{}^{d}{}_{f}\,\omega_{g}{}^{f}{}_{h}\,\omega^{eh}{}_{i}\,\omega^{gi}{}_{j}\,\omega_{b}{}^{jc}\,$ $-\tfrac{1}{64}\omega_{acd}\,\omega_{e}{}^{d}{}_{f}\,\omega_{g}{}^{f}{}_{h}\,\omega^{e}{}_{ij}\,\omega^{gji}\,\omega_{b}{}^{hc}\,$ $-\tfrac{1}{32}\omega_{acd}\,\omega_{e}{}^{d}{}_{f}\,\omega_{g}{}^{f}{}_{h}\,\omega^{gh}{}_{i}\,\omega^{ei}{}_{j}\,\omega_{b}{}^{jc}\,$ $-\tfrac{1}{48}\omega_{acd}\,\omega_{e}{}^{d}{}_{f}\,\omega_{g}{}^{f}{}_{h}\,\omega^{gh}{}_{i}\,\omega_{j}{}^{ic}\,\check\omega_{b}{}^{je}\,$ $-\tfrac{1}{24}\omega_{acd}\,\omega_{e}{}^{d}{}_{f}\,\omega_{g}{}^{f}{}_{h}\,\omega^{gh}{}_{i}\,\omega_{j}{}^{ic}\,\check\omega^{je}{}_{b}\,$ $-\tfrac{1}{96}\omega_{acd}\,\omega_{e}{}^{d}{}_{f}\,\omega_{g}{}^{f}{}_{h}\,\omega^{gh}{}_{i}\,\omega_{j}{}^{ic}\,\omega_{b}{}^{je}\,$ $-\tfrac{1}{48}\omega_{acd}\,\omega_{e}{}^{d}{}_{f}\,\omega_{g}{}^{f}{}_{h}\,\omega^{gh}{}_{i}\,\omega_{j}{}^{ic}\,\omega^{je}{}_{b}\,$ $-\tfrac{1}{16}\omega_{acd}\,\omega_{e}{}^{d}{}_{f}\,\omega_{g}{}^{f}{}_{h}\,\omega^{g}{}_{ij}\,\omega^{ejc}\,\omega_{b}{}^{hi}\,$ $+\tfrac{1}{36}\omega_{acd}\,\omega_{e}{}^{d}{}_{f}\,\omega_{g}{}^{f}{}_{h}\,\omega_{i}{}^{hc}\,\check\omega^{e}{}_{j}{}^{g}\,\check\omega_{b}{}^{ji}\,$ $+\tfrac{1}{36}\omega_{acd}\,\omega_{e}{}^{d}{}_{f}\,\omega_{g}{}^{f}{}_{h}\,\omega_{i}{}^{hc}\,\check\omega^{e}{}_{j}{}^{g}\,\check\omega^{i}{}_{b}{}^{j}\,$ $+\tfrac{1}{36}\omega_{acd}\,\omega_{e}{}^{d}{}_{f}\,\omega_{g}{}^{f}{}_{h}\,\omega_{i}{}^{hc}\,\check\omega^{e}{}_{j}{}^{g}\,\check\omega^{ji}{}_{b}\,$ $+\tfrac{1}{72}\omega_{acd}\,\omega_{e}{}^{d}{}_{f}\,\omega_{g}{}^{f}{}_{h}\,\omega_{i}{}^{hc}\,\check\omega^{e}{}_{j}{}^{g}\,\omega_{b}{}^{ji}\,$ $+\tfrac{1}{72}\omega_{acd}\,\omega_{e}{}^{d}{}_{f}\,\omega_{g}{}^{f}{}_{h}\,\omega_{i}{}^{hc}\,\check\omega^{e}{}_{j}{}^{g}\,\omega^{i}{}_{b}{}^{j}\,$ $+\tfrac{1}{72}\omega_{acd}\,\omega_{e}{}^{d}{}_{f}\,\omega_{g}{}^{f}{}_{h}\,\omega_{i}{}^{hc}\,\check\omega^{e}{}_{j}{}^{g}\,\omega^{ji}{}_{b}\,$ $+\tfrac{1}{36}\omega_{acd}\,\omega_{e}{}^{d}{}_{f}\,\omega_{g}{}^{f}{}_{h}\,\omega_{i}{}^{hc}\,\check\omega^{ge}{}_{j}\,\check\omega_{b}{}^{ji}\,$ $+\tfrac{1}{36}\omega_{acd}\,\omega_{e}{}^{d}{}_{f}\,\omega_{g}{}^{f}{}_{h}\,\omega_{i}{}^{hc}\,\check\omega^{ge}{}_{j}\,\check\omega^{i}{}_{b}{}^{j}\,$ $+\tfrac{1}{36}\omega_{acd}\,\omega_{e}{}^{d}{}_{f}\,\omega_{g}{}^{f}{}_{h}\,\omega_{i}{}^{hc}\,\check\omega^{ge}{}_{j}\,\check\omega^{ji}{}_{b}\,$ $+\tfrac{1}{72}\omega_{acd}\,\omega_{e}{}^{d}{}_{f}\,\omega_{g}{}^{f}{}_{h}\,\omega_{i}{}^{hc}\,\check\omega^{ge}{}_{j}\,\omega_{b}{}^{ji}\,$ $+\tfrac{1}{72}\omega_{acd}\,\omega_{e}{}^{d}{}_{f}\,\omega_{g}{}^{f}{}_{h}\,\omega_{i}{}^{hc}\,\check\omega^{ge}{}_{j}\,\omega^{i}{}_{b}{}^{j}\,$ $+\tfrac{1}{72}\omega_{acd}\,\omega_{e}{}^{d}{}_{f}\,\omega_{g}{}^{f}{}_{h}\,\omega_{i}{}^{hc}\,\check\omega^{ge}{}_{j}\,\omega^{ji}{}_{b}\,$ $+\tfrac{1}{36}\omega_{acd}\,\omega_{e}{}^{d}{}_{f}\,\omega_{g}{}^{f}{}_{h}\,\omega_{i}{}^{hc}\,\check\omega_{j}{}^{ge}\,\check\omega_{b}{}^{ji}\,$ $+\tfrac{1}{36}\omega_{acd}\,\omega_{e}{}^{d}{}_{f}\,\omega_{g}{}^{f}{}_{h}\,\omega_{i}{}^{hc}\,\check\omega_{j}{}^{ge}\,\check\omega^{i}{}_{b}{}^{j}\,$ $+\tfrac{1}{36}\omega_{acd}\,\omega_{e}{}^{d}{}_{f}\,\omega_{g}{}^{f}{}_{h}\,\omega_{i}{}^{hc}\,\check\omega_{j}{}^{ge}\,\check\omega^{ji}{}_{b}\,$ $+\tfrac{1}{72}\omega_{acd}\,\omega_{e}{}^{d}{}_{f}\,\omega_{g}{}^{f}{}_{h}\,\omega_{i}{}^{hc}\,\check\omega_{j}{}^{ge}\,\omega_{b}{}^{ji}\,$ $+\tfrac{1}{72}\omega_{acd}\,\omega_{e}{}^{d}{}_{f}\,\omega_{g}{}^{f}{}_{h}\,\omega_{i}{}^{hc}\,\check\omega_{j}{}^{ge}\,\omega^{i}{}_{b}{}^{j}\,$ $+\tfrac{1}{72}\omega_{acd}\,\omega_{e}{}^{d}{}_{f}\,\omega_{g}{}^{f}{}_{h}\,\omega_{i}{}^{hc}\,\check\omega_{j}{}^{ge}\,\omega^{ji}{}_{b}\,$ $+\tfrac{1}{24}\omega_{acd}\,\omega_{e}{}^{d}{}_{f}\,\omega_{g}{}^{f}{}_{h}\,\omega_{i}{}^{h}{}_{j}\,\check\omega^{gie}\,\omega_{b}{}^{jc}\,$ $+\tfrac{1}{12}\omega_{acd}\,\omega_{e}{}^{d}{}_{f}\,\omega_{g}{}^{f}{}_{h}\,\omega_{i}{}^{h}{}_{j}\,\check\omega^{ieg}\,\omega_{b}{}^{jc}\,$ $+\tfrac{1}{16}\omega_{acd}\,\omega_{e}{}^{d}{}_{f}\,\omega_{g}{}^{f}{}_{h}\,\omega_{i}{}^{h}{}_{j}\,\omega^{ejc}\,\check\omega_{b}{}^{ig}\,$ $+\tfrac{1}{8}\omega_{acd}\,\omega_{e}{}^{d}{}_{f}\,\omega_{g}{}^{f}{}_{h}\,\omega_{i}{}^{h}{}_{j}\,\omega^{ejc}\,\check\omega^{ig}{}_{b}\,$ $+\tfrac{1}{32}\omega_{acd}\,\omega_{e}{}^{d}{}_{f}\,\omega_{g}{}^{f}{}_{h}\,\omega_{i}{}^{h}{}_{j}\,\omega^{ejc}\,\omega_{b}{}^{ig}\,$ $+\tfrac{1}{16}\omega_{acd}\,\omega_{e}{}^{d}{}_{f}\,\omega_{g}{}^{f}{}_{h}\,\omega_{i}{}^{h}{}_{j}\,\omega^{ejc}\,\omega^{ig}{}_{b}\,$ $+\tfrac{1}{24}\omega_{acd}\,\omega_{e}{}^{d}{}_{f}\,\omega_{g}{}^{f}{}_{h}\,\omega_{i}{}^{h}{}_{j}\,\omega^{gjc}\,\check\omega_{b}{}^{ie}\,$ $+\tfrac{1}{24}\omega_{acd}\,\omega_{e}{}^{d}{}_{f}\,\omega_{g}{}^{f}{}_{h}\,\omega_{i}{}^{h}{}_{j}\,\omega^{gjc}\,\check\omega^{e}{}_{b}{}^{i}\,$ $+\tfrac{1}{24}\omega_{acd}\,\omega_{e}{}^{d}{}_{f}\,\omega_{g}{}^{f}{}_{h}\,\omega_{i}{}^{h}{}_{j}\,\omega^{gjc}\,\check\omega^{ie}{}_{b}\,$ $+\tfrac{1}{48}\omega_{acd}\,\omega_{e}{}^{d}{}_{f}\,\omega_{g}{}^{f}{}_{h}\,\omega_{i}{}^{h}{}_{j}\,\omega^{gjc}\,\omega_{b}{}^{ie}\,$ $+\tfrac{1}{48}\omega_{acd}\,\omega_{e}{}^{d}{}_{f}\,\omega_{g}{}^{f}{}_{h}\,\omega_{i}{}^{h}{}_{j}\,\omega^{gjc}\,\omega^{e}{}_{b}{}^{i}\,$ $+\tfrac{1}{48}\omega_{acd}\,\omega_{e}{}^{d}{}_{f}\,\omega_{g}{}^{f}{}_{h}\,\omega_{i}{}^{h}{}_{j}\,\omega^{gjc}\,\omega^{ie}{}_{b}\,$ $-\tfrac{1}{12}\omega_{acd}\,\omega_{e}{}^{d}{}_{f}\,\omega_{g}{}^{f}{}_{h}\,\omega_{i}{}^{h}{}_{j}\,\omega^{ijc}\,\check\omega_{b}{}^{ge}\,$ $-\tfrac{1}{12}\omega_{acd}\,\omega_{e}{}^{d}{}_{f}\,\omega_{g}{}^{f}{}_{h}\,\omega_{i}{}^{h}{}_{j}\,\omega^{ijc}\,\check\omega^{e}{}_{b}{}^{g}\,$ $-\tfrac{1}{12}\omega_{acd}\,\omega_{e}{}^{d}{}_{f}\,\omega_{g}{}^{f}{}_{h}\,\omega_{i}{}^{h}{}_{j}\,\omega^{ijc}\,\check\omega^{ge}{}_{b}\,$ $-\tfrac{1}{24}\omega_{acd}\,\omega_{e}{}^{d}{}_{f}\,\omega_{g}{}^{f}{}_{h}\,\omega_{i}{}^{h}{}_{j}\,\omega^{ijc}\,\omega_{b}{}^{ge}\,$ $-\tfrac{1}{24}\omega_{acd}\,\omega_{e}{}^{d}{}_{f}\,\omega_{g}{}^{f}{}_{h}\,\omega_{i}{}^{h}{}_{j}\,\omega^{ijc}\,\omega^{e}{}_{b}{}^{g}\,$ $-\tfrac{1}{24}\omega_{acd}\,\omega_{e}{}^{d}{}_{f}\,\omega_{g}{}^{f}{}_{h}\,\omega_{i}{}^{h}{}_{j}\,\omega^{ijc}\,\omega^{ge}{}_{b}\,$ $-\tfrac{1}{12}\omega_{acd}\,\omega_{e}{}^{d}{}_{f}\,\omega_{g}{}^{f}{}_{h}\,\omega_{ij}{}^{c}\,\check\omega^{gie}\,\omega_{b}{}^{hj}\,$ $-\tfrac{1}{24}\omega_{acd}\,\omega_{e}{}^{d}{}_{f}\,\omega_{g}{}^{f}{}_{h}\,\omega_{ij}{}^{c}\,\check\omega^{ieg}\,\omega_{b}{}^{hj}\,$ $-\tfrac{1}{32}\omega_{acd}\,\omega_{e}{}^{d}{}_{f}\,\omega_{gh}{}^{c}\,\check\omega_{i}{}^{g}{}_{j}\,\check\omega^{iej}\,\omega_{b}{}^{fh}\,$ $+\tfrac{1}{64}\omega_{acd}\,\omega_{e}{}^{d}{}_{f}\,\omega_{gh}{}^{c}\,\omega^{e}{}_{ij}\,\omega^{gji}\,\omega_{b}{}^{fh}\,$ $-\tfrac{1}{16}\omega_{acd}\,\omega_{e}{}^{d}{}_{f}\,\omega_{ghi}\,\omega^{ei}{}_{j}\,\omega^{gjc}\,\omega_{b}{}^{fh}\,$ $-\tfrac{1}{16}\omega_{acd}\,\omega_{e}{}^{d}{}_{f}\,\omega_{ghi}\,\omega_{j}{}^{ih}\,\check\omega^{cje}\,\check\omega^{fg}{}_{b}\,$ $+\tfrac{1}{32}\omega_{acd}\,\omega_{e}{}^{d}{}_{f}\,\omega_{ghi}\,\omega_{j}{}^{ih}\,\check\omega^{fge}\,\check\omega^{cj}{}_{b}\,$ $+\tfrac{1}{72}\omega_{acd}\,\omega_{efg}\,\omega^{ed}{}_{h}\,\omega^{gh}{}_{i}\,\omega_{j}{}^{ic}\,\check\omega_{b}{}^{fj}\,$ $+\tfrac{1}{72}\omega_{acd}\,\omega_{efg}\,\omega^{ed}{}_{h}\,\omega^{gh}{}_{i}\,\omega_{j}{}^{ic}\,\check\omega^{fj}{}_{b}\,$ $+\tfrac{1}{72}\omega_{acd}\,\omega_{efg}\,\omega^{ed}{}_{h}\,\omega^{gh}{}_{i}\,\omega_{j}{}^{ic}\,\check\omega^{j}{}_{b}{}^{f}\,$ $+\tfrac{1}{144}\omega_{acd}\,\omega_{efg}\,\omega^{ed}{}_{h}\,\omega^{gh}{}_{i}\,\omega_{j}{}^{ic}\,\omega_{b}{}^{fj}\,$ $+\tfrac{1}{144}\omega_{acd}\,\omega_{efg}\,\omega^{ed}{}_{h}\,\omega^{gh}{}_{i}\,\omega_{j}{}^{ic}\,\omega^{fj}{}_{b}\,$ $+\tfrac{1}{144}\omega_{acd}\,\omega_{efg}\,\omega^{ed}{}_{h}\,\omega^{gh}{}_{i}\,\omega_{j}{}^{ic}\,\omega^{j}{}_{b}{}^{f}\,$ $-\tfrac{1}{16}\omega_{acd}\,\omega_{efg}\,\omega^{eg}{}_{h}\,\omega_{i}{}^{h}{}_{j}\,\omega^{ijc}\,\omega_{b}{}^{df}\,$ $-\tfrac{1}{128}\omega_{acd}\,\omega_{efg}\,\omega^{fd}{}_{h}\,\omega^{ehc}\,\omega^{g}{}_{ij}\,\omega_{b}{}^{ji}\,$ $+\tfrac{1}{72}\omega_{acd}\,\omega_{efg}\,\omega^{fd}{}_{h}\,\omega^{eh}{}_{i}\,\omega_{j}{}^{ic}\,\check\omega_{b}{}^{gj}\,$ $+\tfrac{1}{72}\omega_{acd}\,\omega_{efg}\,\omega^{fd}{}_{h}\,\omega^{eh}{}_{i}\,\omega_{j}{}^{ic}\,\check\omega^{gj}{}_{b}\,$ $+\tfrac{1}{72}\omega_{acd}\,\omega_{efg}\,\omega^{fd}{}_{h}\,\omega^{eh}{}_{i}\,\omega_{j}{}^{ic}\,\check\omega^{j}{}_{b}{}^{g}\,$ $+\tfrac{1}{144}\omega_{acd}\,\omega_{efg}\,\omega^{fd}{}_{h}\,\omega^{eh}{}_{i}\,\omega_{j}{}^{ic}\,\omega_{b}{}^{gj}\,$ $+\tfrac{1}{144}\omega_{acd}\,\omega_{efg}\,\omega^{fd}{}_{h}\,\omega^{eh}{}_{i}\,\omega_{j}{}^{ic}\,\omega^{gj}{}_{b}\,$ $+\tfrac{1}{144}\omega_{acd}\,\omega_{efg}\,\omega^{fd}{}_{h}\,\omega^{eh}{}_{i}\,\omega_{j}{}^{ic}\,\omega^{j}{}_{b}{}^{g}\,$ $+\tfrac{1}{24}\omega_{acd}\,\omega_{efg}\,\omega^{fd}{}_{h}\,\omega^{gh}{}_{i}\,\omega^{ei}{}_{j}\,\omega_{b}{}^{jc}\,$ $-\tfrac{1}{48}\omega_{acd}\,\omega_{efg}\,\omega^{fd}{}_{h}\,\omega^{gh}{}_{i}\,\omega^{e}{}_{j}{}^{c}\,\omega_{b}{}^{ij}\,$ $+\tfrac{1}{48}\omega_{acd}\,\omega_{efg}\,\omega^{gd}{}_{h}\,\omega^{eh}{}_{i}\,\omega^{fi}{}_{j}\,\omega_{b}{}^{jc}\,$ $-\tfrac{1}{24}\omega_{acd}\,\omega_{efg}\,\omega^{gd}{}_{h}\,\omega^{eh}{}_{i}\,\omega^{f}{}_{j}{}^{c}\,\omega_{b}{}^{ij}\,$ $-\tfrac{1}{256}\omega_{acd}\,\omega_{efg}\,\omega^{gd}{}_{h}\,\omega^{fhc}\,\omega^{e}{}_{ij}\,\omega_{b}{}^{ji}\,$ $+\tfrac{1}{72}\omega_{acd}\,\omega_{efg}\,\omega^{gd}{}_{h}\,\omega^{fh}{}_{i}\,\omega_{j}{}^{ic}\,\check\omega_{b}{}^{ej}\,$ $+\tfrac{1}{72}\omega_{acd}\,\omega_{efg}\,\omega^{gd}{}_{h}\,\omega^{fh}{}_{i}\,\omega_{j}{}^{ic}\,\check\omega^{ej}{}_{b}\,$ $+\tfrac{1}{72}\omega_{acd}\,\omega_{efg}\,\omega^{gd}{}_{h}\,\omega^{fh}{}_{i}\,\omega_{j}{}^{ic}\,\check\omega^{j}{}_{b}{}^{e}\,$ $+\tfrac{1}{144}\omega_{acd}\,\omega_{efg}\,\omega^{gd}{}_{h}\,\omega^{fh}{}_{i}\,\omega_{j}{}^{ic}\,\omega_{b}{}^{ej}\,$ $+\tfrac{1}{144}\omega_{acd}\,\omega_{efg}\,\omega^{gd}{}_{h}\,\omega^{fh}{}_{i}\,\omega_{j}{}^{ic}\,\omega^{ej}{}_{b}\,$ $+\tfrac{1}{144}\omega_{acd}\,\omega_{efg}\,\omega^{gd}{}_{h}\,\omega^{fh}{}_{i}\,\omega_{j}{}^{ic}\,\omega^{j}{}_{b}{}^{e}\,$ $+\tfrac{1}{32}\omega_{acd}\,\omega_{efg}\,\omega_{h}{}^{gc}\,\check\omega_{i}{}^{h}{}_{j}\,\check\omega^{iej}\,\omega_{b}{}^{df}\,$ $+\tfrac{1}{96}\omega_{acd}\,\omega_{efg}\,\omega_{h}{}^{gf}\,\check\omega^{de}{}_{i}\,\check\omega^{ch}{}_{j}\,\check\omega_{b}{}^{ji}\,$ $+\tfrac{1}{48}\omega_{acd}\,\omega_{efg}\,\omega_{h}{}^{gf}\,\check\omega^{de}{}_{i}\,\check\omega^{ch}{}_{j}\,\check\omega^{ji}{}_{b}\,$ $+\tfrac{1}{192}\omega_{acd}\,\omega_{efg}\,\omega_{h}{}^{gf}\,\check\omega^{de}{}_{i}\,\check\omega^{ch}{}_{j}\,\omega_{b}{}^{ji}\,$ $+\tfrac{1}{96}\omega_{acd}\,\omega_{efg}\,\omega_{h}{}^{gf}\,\check\omega^{de}{}_{i}\,\check\omega^{ch}{}_{j}\,\omega^{ji}{}_{b}\,$ $+\tfrac{1}{64}\omega_{acd}\,\omega_{efg}\,\omega_{h}{}^{gf}\,\check\omega^{de}{}_{i}\,\check\omega_{j}{}^{hi}\,\omega_{b}{}^{jc}\,$ $+\tfrac{1}{16}\omega_{acd}\,\omega_{efg}\,\omega_{h}{}^{g}{}_{i}\,\check\omega^{de}{}_{j}\,\check\omega^{chj}\,\omega_{b}{}^{if}\,$ $-\tfrac{1}{16}\omega_{acd}\,\omega_{efg}\,\omega_{h}{}^{g}{}_{i}\,\omega_{j}{}^{if}\,\check\omega^{dej}\,\check\omega^{ch}{}_{b}\,$ $+\tfrac{1}{36}\omega_{cad}\,\omega^{d}{}_{ef}\,\omega_{g}{}^{f}{}_{h}\,\omega_{i}{}^{h}{}_{j}\,\omega^{cje}\,\check\omega^{gi}{}_{b}\,$ $+\tfrac{1}{144}\omega_{cad}\,\omega^{d}{}_{ef}\,\omega_{g}{}^{f}{}_{h}\,\omega_{i}{}^{h}{}_{j}\,\omega^{cje}\,\omega^{gi}{}_{b}\,$ $-\tfrac{1}{1152}\omega_{cda}\,\omega^{c}{}_{ef}\,\omega_{g}{}^{fe}\,\omega^{d}{}_{hi}\,\omega_{j}{}^{ih}\,\omega^{g}{}_{b}{}^{j}\,$ $-\tfrac{1}{1152}\omega_{cda}\,\omega^{c}{}_{ef}\,\omega_{g}{}^{fe}\,\omega^{d}{}_{hi}\,\omega_{j}{}^{ih}\,\omega^{jg}{}_{b}\,$ $+\tfrac{1}{36}\omega_{cda}\,\omega^{c}{}_{ef}\,\omega_{g}{}^{f}{}_{h}\,\omega_{i}{}^{h}{}_{j}\,\omega^{dje}\,\check\omega_{b}{}^{gi}\,$ $+\tfrac{1}{36}\omega_{cda}\,\omega^{c}{}_{ef}\,\omega_{g}{}^{f}{}_{h}\,\omega_{i}{}^{h}{}_{j}\,\omega^{dje}\,\check\omega^{gi}{}_{b}\,$ $+\tfrac{1}{72}\omega_{cda}\,\omega^{c}{}_{ef}\,\omega_{g}{}^{f}{}_{h}\,\omega_{i}{}^{h}{}_{j}\,\omega^{dje}\,\omega_{b}{}^{gi}\,$ $+\tfrac{1}{144}\omega_{cda}\,\omega^{c}{}_{ef}\,\omega_{g}{}^{f}{}_{h}\,\omega_{i}{}^{h}{}_{j}\,\omega^{dje}\,\omega^{gi}{}_{b}\,$
\end{flushleft}
}

\section{The cubic transformation in supergravity variables}
\label{app:gs3sugra}

This appendix contains the cubic term of the generalized Green--Schwarz transformation \eqref{vieltransf} in terms of the fields of the double frame in the gauge \eqref{vielgauge}, in the notation of section \ref{sec:vielbein}. It follows from the list of appendix \ref{app:gs3} with the dictionary \eqref{omegapm}, $D_{\un a}=D_{\ov a}=\frac{1}{\sqrt2}D_{a}$ and $\tilde\Lambda_{ab}=\Lambda_{\ov a\ov b}$, and it is the continuation of \eqref{Delta12sugra}. As in appendix \ref{app:viel3} we write $\omega_{abc}\equiv\omega^{(-)}_{abc}$ and $\check\omega_{abc}\equiv\omega^{(+)}_{abc}$, the flat indices are raised and lowered with $g_{ab}$, each derivative $D_{a}=\bar e^{\mu}{}_{a}\partial_{\mu}$ acts on the object to its right, and the terms are grouped by the number of connections and of derivatives. The free indices are those of $\Delta^{(3)}{}_{b}{}^{a}$. The result is
\begin{equation}
b^{-3}\,\Delta^{(3)}{}_{b}{}^{a}=\text{the sum of the $464$ terms listed below.}
\label{gs3sugra}
\end{equation}
No use has been made of the Bianchi identities or of the commutator of two derivatives, so the list is not minimal.

{\small
\paragraph*{Terms with 1 connection and 5 derivatives (1 term).}\nopagebreak
\begin{flushleft}\scriptsize
$-\tfrac{1}{16}D_{c}D_{d}\omega_{bef}\,D^{a}D^{c}D^{d}\tilde\Lambda^{fe}\,$
\end{flushleft}

\paragraph*{Terms with 2 connections and 4 derivatives (29 terms).}\nopagebreak
\begin{flushleft}\scriptsize
$\tfrac{1}{8}D_{c}\omega_{fde}\,D^{a}D^{c}\tilde\Lambda^{d}{}_{g}\,D_{b}\omega^{feg}\,$ $-\tfrac{1}{4}D_{c}\omega_{fde}\,D^{a}D^{c}\tilde\Lambda^{d}{}_{g}\,D^{f}\omega_{b}{}^{eg}\,$ $-\tfrac{1}{32}D_{c}\omega_{fde}\,D^{a}D_{g}\tilde\Lambda^{de}\,D_{b}\omega^{fgc}\,$ $+\tfrac{1}{16}D_{c}\omega_{fde}\,D^{a}D_{g}\tilde\Lambda^{de}\,D^{f}\omega_{b}{}^{gc}\,$ $+\tfrac{1}{32}D_{c}\omega_{fde}\,D^{a}\tilde\Lambda^{c}{}_{g}\,D_{b}D^{g}\omega^{fed}\,$ $-\tfrac{1}{16}D_{c}\omega_{fde}\,D^{a}\tilde\Lambda^{c}{}_{g}\,D^{f}D^{g}\omega_{b}{}^{ed}\,$ $+\tfrac{1}{16}D_{c}\omega_{fde}\,D^{a}\tilde\Lambda^{e}{}_{g}\,D_{b}D^{c}\omega^{fgd}\,$ $-\tfrac{1}{8}D_{c}\omega_{fde}\,D^{a}\tilde\Lambda^{e}{}_{g}\,D^{f}D^{c}\omega_{b}{}^{gd}\,$ $-\tfrac{1}{32}D_{c}\omega_{fde}\,D^{a}D^{f}\tilde\Lambda_{g}{}^{c}\,D^{g}\omega_{b}{}^{ed}\,$ $-\tfrac{1}{8}D_{c}\omega_{fde}\,D^{c}\omega_{b}{}^{e}{}_{g}\,D^{a}D^{f}\tilde\Lambda^{gd}\,$ $+\tfrac{1}{16}D_{c}\omega_{bde}\,D^{a}\omega_{g}{}^{e}{}_{f}\,D^{c}D^{g}\tilde\Lambda^{fd}\,$ $+\tfrac{1}{16}D_{c}\omega_{bde}\,D^{a}\omega_{g}{}^{e}{}_{f}\,D^{g}D^{c}\tilde\Lambda^{fd}\,$ $-\tfrac{1}{32}D_{c}\omega_{bde}\,D^{a}\omega_{fg}{}^{c}\,D^{f}D^{g}\tilde\Lambda^{ed}\,$ $+\tfrac{1}{8}D_{c}\omega_{bde}\,D^{a}D^{c}\omega_{f}{}^{e}{}_{g}\,D^{f}\tilde\Lambda^{gd}\,$ $-\tfrac{1}{32}D_{c}\omega_{bde}\,D_{f}\tilde\Lambda^{c}{}_{g}\,D^{a}D^{g}\omega^{fed}\,$ $+\tfrac{1}{32}\omega_{ecd}\,D^{a}D^{d}\tilde\Lambda_{fg}\,D_{b}D^{c}\omega^{egf}\,$ $-\tfrac{1}{16}\omega_{ecd}\,D^{a}D^{d}\tilde\Lambda_{fg}\,D^{e}D^{c}\omega_{b}{}^{gf}\,$ $+\tfrac{1}{8}\omega_{ecd}\,D^{a}D_{f}\tilde\Lambda^{c}{}_{g}\,D^{f}D_{b}\omega^{edg}\,$ $-\tfrac{1}{4}\omega_{ecd}\,D^{a}D_{f}\tilde\Lambda^{c}{}_{g}\,D^{f}D^{e}\omega_{b}{}^{dg}\,$ $+\tfrac{1}{16}\omega_{ecd}\,D_{f}\check\omega_{g}{}^{e}{}_{b}\,D^{a}D^{f}D^{g}\tilde\Lambda^{dc}\,$ $-\tfrac{1}{16}D^{a}D_{c}D_{d}\tilde\Lambda_{ef}\,D^{d}\omega_{b}{}^{f}{}_{g}\,\omega^{ceg}\,$ $+\tfrac{1}{32}D^{a}D_{c}D_{d}\tilde\Lambda_{ef}\,D_{g}\omega^{cfe}\,\omega_{b}{}^{dg}\,$ $-\tfrac{1}{16}D^{a}D_{c}D_{d}\tilde\Lambda_{ef}\,D^{d}\omega^{ce}{}_{g}\,\omega_{b}{}^{fg}\,$ $-\tfrac{1}{32}D^{a}D_{c}D_{d}\tilde\Lambda_{ef}\,D_{g}\omega_{b}{}^{fe}\,\omega^{cdg}\,$ $-\tfrac{1}{16}D^{a}D_{c}D_{d}\tilde\Lambda_{ef}\,D^{d}\omega_{g}{}^{fe}\,\check\omega^{c}{}_{b}{}^{g}\,$ $-\tfrac{1}{16}D^{a}D_{c}D_{d}\tilde\Lambda_{ef}\,D^{c}\omega_{g}{}^{fe}\,\check\omega^{d}{}_{b}{}^{g}\,$ $-\tfrac{1}{32}D^{a}D_{c}\omega_{fde}\,\omega_{b}{}^{c}{}_{g}\,D^{f}D^{g}\tilde\Lambda^{ed}\,$ $+\tfrac{1}{16}D^{a}D_{c}\omega_{fde}\,\omega_{bg}{}^{d}\,D^{f}D^{c}\tilde\Lambda^{eg}\,$ $-\tfrac{1}{16}D^{a}D_{c}D_{d}\tilde\Lambda_{ef}\,D^{c}\omega_{b}{}^{f}{}_{g}\,\omega^{deg}\,$
\end{flushleft}

\paragraph*{Terms with 3 connections and 3 derivatives (138 terms).}\nopagebreak
\begin{flushleft}\scriptsize
$\tfrac{1}{32}D^{a}\tilde\Lambda_{cd}\,D^{c}\omega_{gef}\,D_{b}\check\omega^{dg}{}_{h}\,\omega^{hfe}\,$ $-\tfrac{1}{16}D^{a}\tilde\Lambda_{cd}\,D^{c}\omega_{gef}\,D^{g}\check\omega^{d}{}_{bh}\,\omega^{hfe}\,$ $-\tfrac{1}{16}D^{a}\tilde\Lambda_{cd}\,D^{c}\omega_{gef}\,D^{g}\omega_{h}{}^{fe}\,\check\omega^{d}{}_{b}{}^{h}\,$ $+\tfrac{1}{32}D^{a}\tilde\Lambda_{cd}\,D^{c}\omega_{gef}\,D_{b}\omega_{h}{}^{fe}\,\check\omega^{dgh}\,$ $-\tfrac{1}{16}D^{a}\tilde\Lambda_{cd}\,D^{c}\omega_{gef}\,D^{d}\omega^{ge}{}_{h}\,\omega_{b}{}^{fh}\,$ $-\tfrac{1}{16}D^{a}\tilde\Lambda_{cd}\,D^{c}\omega_{gef}\,D_{h}\omega_{b}{}^{fe}\,\omega^{gdh}\,$ $+\tfrac{1}{48}D^{a}\tilde\Lambda_{cd}\,D^{c}\omega_{gef}\,\check\omega_{b}{}^{g}{}_{h}\,D^{d}\omega^{hfe}\,$ $+\tfrac{1}{96}D^{a}\tilde\Lambda_{cd}\,D^{c}\omega_{gef}\,\omega_{b}{}^{g}{}_{h}\,D^{d}\omega^{hfe}\,$ $+\tfrac{1}{24}D^{a}\tilde\Lambda_{cd}\,D^{c}\omega_{gef}\,\check\omega^{g}{}_{hb}\,D^{d}\omega^{hfe}\,$ $+\tfrac{1}{48}D^{a}\tilde\Lambda_{cd}\,D^{c}\omega_{gef}\,\omega^{g}{}_{hb}\,D^{d}\omega^{hfe}\,$ $+\tfrac{5}{32}D^{a}\tilde\Lambda_{cd}\,\omega_{f}{}^{d}{}_{e}\,D^{f}\omega_{h}{}^{e}{}_{g}\,D_{b}\omega^{hgc}\,$ $-\tfrac{1}{4}D^{a}\tilde\Lambda_{cd}\,\omega_{f}{}^{d}{}_{e}\,D^{f}\omega_{h}{}^{e}{}_{g}\,D^{h}\omega_{b}{}^{gc}\,$ $+\tfrac{3}{32}D^{a}\tilde\Lambda_{cd}\,\omega_{f}{}^{d}{}_{e}\,\omega_{h}{}^{c}{}_{g}\,D_{b}D^{h}\omega^{feg}\,$ $-\tfrac{1}{8}D^{a}\tilde\Lambda_{cd}\,\omega_{f}{}^{d}{}_{e}\,\omega_{h}{}^{c}{}_{g}\,D^{f}D^{h}\omega_{b}{}^{eg}\,$ $+\tfrac{1}{32}D^{a}\tilde\Lambda_{cd}\,\omega_{f}{}^{d}{}_{e}\,D^{c}\omega_{bgh}\,D^{e}\omega^{fhg}\,$ $+\tfrac{1}{8}D^{a}\tilde\Lambda_{cd}\,\omega_{f}{}^{d}{}_{e}\,D_{g}\omega_{bh}{}^{c}\,D^{g}\omega^{feh}\,$ $-\tfrac{3}{32}D^{a}\tilde\Lambda_{cd}\,\omega_{f}{}^{d}{}_{e}\,D_{g}\omega^{fe}{}_{h}\,D_{b}\omega^{ghc}\,$ $-\tfrac{1}{8}D^{a}\tilde\Lambda_{cd}\,D_{e}\omega_{g}{}^{c}{}_{f}\,D^{e}\omega_{b}{}^{f}{}_{h}\,\omega^{gdh}\,$ $+\tfrac{1}{8}D^{a}\tilde\Lambda_{cd}\,D_{e}\omega_{g}{}^{c}{}_{f}\,D^{g}\omega_{h}{}^{df}\,\check\omega^{e}{}_{b}{}^{h}\,$ $-\tfrac{1}{16}D^{a}\tilde\Lambda_{cd}\,D_{e}\omega_{g}{}^{c}{}_{f}\,D_{b}\omega_{h}{}^{df}\,\check\omega^{egh}\,$ $+\tfrac{1}{16}D^{a}\tilde\Lambda_{cd}\,D_{e}\omega_{g}{}^{c}{}_{f}\,D^{e}\omega^{gf}{}_{h}\,\omega_{b}{}^{dh}\,$ $-\tfrac{1}{24}D^{a}\tilde\Lambda_{cd}\,D_{e}\omega_{g}{}^{c}{}_{f}\,\check\omega_{b}{}^{g}{}_{h}\,D^{e}\omega^{hdf}\,$ $-\tfrac{1}{48}D^{a}\tilde\Lambda_{cd}\,D_{e}\omega_{g}{}^{c}{}_{f}\,\omega_{b}{}^{g}{}_{h}\,D^{e}\omega^{hdf}\,$ $-\tfrac{1}{12}D^{a}\tilde\Lambda_{cd}\,D_{e}\omega_{g}{}^{c}{}_{f}\,\check\omega^{g}{}_{hb}\,D^{e}\omega^{hdf}\,$ $-\tfrac{1}{24}D^{a}\tilde\Lambda_{cd}\,D_{e}\omega_{g}{}^{c}{}_{f}\,\omega^{g}{}_{hb}\,D^{e}\omega^{hdf}\,$ $-\tfrac{3}{32}D^{a}\tilde\Lambda_{cd}\,D_{e}\omega_{g}{}^{c}{}_{f}\,D_{b}\omega^{gf}{}_{h}\,\omega^{edh}\,$ $+\tfrac{1}{16}D^{a}\tilde\Lambda_{cd}\,D_{e}\omega_{g}{}^{c}{}_{f}\,D_{b}\omega^{ef}{}_{h}\,\omega^{gdh}\,$ $-\tfrac{1}{16}D^{a}\tilde\Lambda_{cd}\,D_{e}\omega_{g}{}^{c}{}_{f}\,D_{b}\omega^{gd}{}_{h}\,\omega^{efh}\,$ $+\tfrac{1}{8}D^{a}\tilde\Lambda_{cd}\,D_{e}\omega_{g}{}^{c}{}_{f}\,D^{g}\omega_{b}{}^{f}{}_{h}\,\omega^{edh}\,$ $+\tfrac{1}{32}D^{a}\tilde\Lambda_{cd}\,D_{e}\omega_{g}{}^{c}{}_{f}\,D_{b}\omega^{ed}{}_{h}\,\omega^{gfh}\,$ $-\tfrac{1}{16}D^{a}\tilde\Lambda_{cd}\,D_{e}\omega_{g}{}^{d}{}_{f}\,D_{h}\omega^{gfc}\,\omega_{b}{}^{eh}\,$ $+\tfrac{1}{16}D^{a}\tilde\Lambda_{cd}\,D_{e}\omega_{g}{}^{d}{}_{f}\,D^{e}\omega^{gc}{}_{h}\,\omega_{b}{}^{fh}\,$ $+\tfrac{1}{16}D^{a}\tilde\Lambda_{cd}\,D_{e}\omega_{g}{}^{d}{}_{f}\,D_{h}\omega_{b}{}^{fc}\,\omega^{geh}\,$ $+\tfrac{1}{16}D^{a}\tilde\Lambda_{cd}\,D_{b}D_{e}\omega_{g}{}^{c}{}_{f}\,\omega^{ef}{}_{h}\,\omega^{gdh}\,$ $+\tfrac{1}{32}D^{a}\tilde\Lambda_{cd}\,D_{b}D_{e}\omega_{g}{}^{c}{}_{f}\,\omega^{gf}{}_{h}\,\omega^{edh}\,$ $+\tfrac{1}{16}D^{a}\tilde\Lambda_{cd}\,D^{d}\omega_{gef}\,D^{c}\omega_{b}{}^{f}{}_{h}\,\omega^{geh}\,$ $-\tfrac{1}{32}D^{a}\tilde\Lambda_{cd}\,D^{d}\omega_{gef}\,D_{h}\omega^{gfe}\,\omega_{b}{}^{ch}\,$ $+\tfrac{1}{16}D^{a}\tilde\Lambda_{cd}\,D_{e}\omega_{f}{}^{c}{}_{g}\,\omega_{h}{}^{dg}\,D_{b}\check\omega^{ehf}\,$ $-\tfrac{1}{8}D^{a}\tilde\Lambda_{cd}\,D_{e}\omega_{f}{}^{c}{}_{g}\,\omega_{h}{}^{dg}\,D^{f}\check\omega^{eh}{}_{b}\,$ $+\tfrac{1}{16}D^{a}\tilde\Lambda_{cd}\,\omega_{ef}{}^{c}\,\check\omega_{gh}{}^{e}\,D_{b}D^{g}\omega^{hdf}\,$ $-\tfrac{1}{8}D^{a}\tilde\Lambda_{cd}\,\omega_{ef}{}^{c}\,\check\omega_{gh}{}^{e}\,D^{h}D^{g}\omega_{b}{}^{df}\,$ $+\tfrac{1}{32}D^{a}\tilde\Lambda_{cd}\,\omega_{efg}\,\check\omega^{c}{}_{h}{}^{e}\,D_{b}D^{d}\omega^{hgf}\,$ $-\tfrac{1}{16}D^{a}\tilde\Lambda_{cd}\,\omega_{efg}\,\check\omega^{c}{}_{h}{}^{e}\,D^{h}D^{d}\omega_{b}{}^{gf}\,$ $-\tfrac{1}{8}D^{a}\tilde\Lambda_{cd}\,D_{e}\omega_{f}{}^{d}{}_{g}\,D^{f}\omega_{b}{}^{c}{}_{h}\,\omega^{egh}\,$ $+\tfrac{1}{8}D^{a}\tilde\Lambda_{cd}\,D_{e}D_{f}\omega_{bg}{}^{c}\,\omega^{ed}{}_{h}\,\omega^{fgh}\,$ $-\tfrac{1}{8}\omega_{ecd}\,D^{a}D_{f}\tilde\Lambda^{c}{}_{g}\,D^{f}\omega_{b}{}^{d}{}_{h}\,\omega^{egh}\,$ $-\tfrac{1}{8}\omega_{ecd}\,D^{a}D_{f}\tilde\Lambda^{c}{}_{g}\,\check\omega^{f}{}_{hb}\,D^{h}\omega^{edg}\,$ $-\tfrac{1}{4}\omega_{ecd}\,D^{a}D_{f}\tilde\Lambda^{c}{}_{g}\,D^{e}\omega_{h}{}^{dg}\,\check\omega^{f}{}_{b}{}^{h}\,$ $+\tfrac{3}{32}\omega_{ecd}\,D^{a}D_{f}\tilde\Lambda^{c}{}_{g}\,D^{f}\omega^{ed}{}_{h}\,\omega_{b}{}^{gh}\,$ $+\tfrac{1}{32}\omega_{ecd}\,D^{a}D^{d}\tilde\Lambda_{fg}\,D_{b}\check\omega^{ce}{}_{h}\,\omega^{hgf}\,$ $-\tfrac{1}{16}\omega_{ecd}\,D^{a}D^{d}\tilde\Lambda_{fg}\,D^{e}\check\omega^{c}{}_{bh}\,\omega^{hgf}\,$ $-\tfrac{1}{16}\omega_{ecd}\,D^{a}D^{d}\tilde\Lambda_{fg}\,D^{e}\omega_{h}{}^{gf}\,\check\omega^{c}{}_{b}{}^{h}\,$ $+\tfrac{1}{32}\omega_{ecd}\,D^{a}D^{d}\tilde\Lambda_{fg}\,D_{b}\omega_{h}{}^{gf}\,\check\omega^{ceh}\,$ $-\tfrac{1}{128}\omega_{ecd}\,D^{a}\omega_{hfg}\,D^{h}\tilde\Lambda^{cd}\,D_{b}\omega^{egf}\,$ $+\tfrac{1}{64}\omega_{ecd}\,D^{a}\omega_{hfg}\,D^{h}\tilde\Lambda^{cd}\,D^{e}\omega_{b}{}^{gf}\,$ $-\tfrac{1}{16}\omega_{ecd}\,D^{a}\omega_{hfg}\,D^{h}\tilde\Lambda^{cg}\,D_{b}\omega^{edf}\,$ $+\tfrac{1}{8}\omega_{ecd}\,D^{a}\omega_{hfg}\,D^{h}\tilde\Lambda^{cg}\,D^{e}\omega_{b}{}^{df}\,$ $-\tfrac{1}{32}\omega_{ecd}\,\omega_{bfg}\,D_{h}\tilde\Lambda^{df}\,D^{a}D^{h}\omega^{egc}\,$ $+\tfrac{1}{16}\omega_{ecd}\,\omega_{bfg}\,D_{h}\tilde\Lambda^{df}\,D^{a}D^{e}\omega^{hgc}\,$ $+\tfrac{1}{32}\omega_{ecd}\,\omega_{bfg}\,D^{a}\check\omega^{fe}{}_{h}\,D^{h}D^{g}\tilde\Lambda^{dc}\,$ $+\tfrac{1}{128}\omega_{ecd}\,D^{a}D_{f}\tilde\Lambda^{cd}\,D_{b}\omega^{e}{}_{gh}\,\omega^{fgh}\,$ $-\tfrac{1}{64}\omega_{ecd}\,D^{a}D_{f}\tilde\Lambda^{cd}\,D^{e}\omega_{bgh}\,\omega^{fgh}\,$ $-\tfrac{1}{16}\omega_{ecd}\,D^{a}D_{f}\tilde\Lambda^{d}{}_{g}\,D^{e}\omega^{fc}{}_{h}\,\omega_{b}{}^{gh}\,$ $+\tfrac{1}{16}\omega_{ecd}\,D^{a}D^{c}\tilde\Lambda_{fg}\,D^{d}\omega^{ef}{}_{h}\,\omega_{b}{}^{gh}\,$ $+\tfrac{1}{32}\omega_{ecd}\,D^{a}D^{c}\tilde\Lambda_{fg}\,D_{h}\omega_{b}{}^{gf}\,\omega^{edh}\,$ $+\tfrac{1}{16}\omega_{ecd}\,D^{a}D_{f}\tilde\Lambda^{c}{}_{g}\,D_{b}\omega^{ed}{}_{h}\,\omega^{fgh}\,$ $-\tfrac{1}{8}\omega_{ecd}\,D^{a}D_{f}\tilde\Lambda^{c}{}_{g}\,D^{e}\omega_{b}{}^{d}{}_{h}\,\omega^{fgh}\,$ $-\tfrac{1}{64}\omega_{ecd}\,D_{f}\omega_{bgh}\,D^{a}\omega^{ehg}\,D^{f}\tilde\Lambda^{dc}\,$ $-\tfrac{1}{8}\omega_{ecd}\,D^{a}D_{f}\tilde\Lambda^{d}{}_{g}\,D^{f}\omega_{b}{}^{g}{}_{h}\,\omega^{ech}\,$ $-\tfrac{1}{32}\omega_{ecd}\,D^{a}D^{e}D^{c}\tilde\Lambda_{fg}\,\omega_{h}{}^{gf}\,\check\omega^{d}{}_{b}{}^{h}\,$ $+\tfrac{1}{32}\omega_{ecd}\,D_{f}D^{e}\tilde\Lambda^{d}{}_{g}\,D^{a}\omega^{fc}{}_{h}\,\omega_{b}{}^{gh}\,$ $-\tfrac{1}{32}\omega_{ecd}\,D^{a}D_{f}D^{e}\tilde\Lambda_{g}{}^{c}\,\omega_{b}{}^{d}{}_{h}\,\omega^{fgh}\,$ $+\tfrac{1}{32}\omega_{ecd}\,D^{a}D_{f}D^{e}\tilde\Lambda^{d}{}_{g}\,\omega_{b}{}^{g}{}_{h}\,\omega^{fch}\,$ $+\tfrac{1}{16}D_{c}\tilde\Lambda_{de}\,D^{a}\omega_{g}{}^{d}{}_{f}\,D^{g}\omega^{cf}{}_{h}\,\omega_{b}{}^{eh}\,$ $-\tfrac{1}{32}D_{c}\tilde\Lambda_{de}\,D^{a}\omega_{g}{}^{d}{}_{f}\,D^{c}\omega^{gf}{}_{h}\,\omega_{b}{}^{eh}\,$ $+\tfrac{3}{32}D_{c}\tilde\Lambda_{de}\,D^{a}\omega_{fgh}\,\omega_{b}{}^{eh}\,D^{f}\omega^{cgd}\,$ $-\tfrac{1}{32}D_{c}\tilde\Lambda_{de}\,D^{a}\omega_{fgh}\,\omega_{b}{}^{eh}\,D^{c}\omega^{fgd}\,$ $+\tfrac{1}{16}D_{c}\tilde\Lambda_{de}\,D^{a}\omega^{ce}{}_{f}\,\omega_{gh}{}^{f}\,D_{b}\omega^{ghd}\,$ $-\tfrac{1}{8}D_{c}\tilde\Lambda_{de}\,D^{a}\omega^{ce}{}_{f}\,\omega_{gh}{}^{f}\,D^{g}\omega_{b}{}^{hd}\,$ $+\tfrac{1}{128}D_{c}\tilde\Lambda_{de}\,D^{a}\omega^{c}{}_{fg}\,\omega_{h}{}^{fg}\,D_{b}\omega^{hed}\,$ $-\tfrac{1}{64}D_{c}\tilde\Lambda_{de}\,D^{a}\omega^{c}{}_{fg}\,\omega_{h}{}^{fg}\,D^{h}\omega_{b}{}^{ed}\,$ $+\tfrac{3}{32}D_{c}\tilde\Lambda_{de}\,\omega_{b}{}^{e}{}_{f}\,\omega_{gh}{}^{f}\,D^{a}D^{g}\omega^{chd}\,$ $-\tfrac{1}{32}D_{c}\tilde\Lambda_{de}\,\omega_{b}{}^{e}{}_{f}\,\omega_{gh}{}^{f}\,D^{a}D^{c}\omega^{ghd}\,$ $-\tfrac{1}{16}D_{c}\tilde\Lambda_{de}\,D^{a}\check\omega_{fg}{}^{c}\,D^{f}\omega_{b}{}^{d}{}_{h}\,\omega^{geh}\,$ $-\tfrac{1}{32}D_{c}\tilde\Lambda_{de}\,D^{a}\check\omega^{e}{}_{f}{}^{c}\,D^{d}\omega_{bgh}\,\omega^{fgh}\,$ $-\tfrac{1}{32}D_{c}\tilde\Lambda_{de}\,D^{d}\omega_{bfg}\,D^{a}\omega_{h}{}^{gf}\,\check\omega^{ech}\,$ $+\tfrac{1}{8}D_{c}\tilde\Lambda_{de}\,D^{a}D_{f}\omega^{c}{}_{g}{}^{d}\,\omega_{h}{}^{eg}\,\check\omega^{f}{}_{b}{}^{h}\,$ $-\tfrac{1}{16}D_{c}\tilde\Lambda_{de}\,D_{f}\omega_{bg}{}^{d}\,D^{a}\omega_{h}{}^{eg}\,\check\omega^{fch}\,$ $-\tfrac{1}{32}D_{c}\tilde\Lambda_{de}\,D^{a}D^{e}\omega^{c}{}_{fg}\,\omega_{h}{}^{gf}\,\check\omega^{d}{}_{b}{}^{h}\,$ $-\tfrac{1}{32}D_{c}\tilde\Lambda_{de}\,D^{a}\omega_{f}{}^{e}{}_{g}\,D^{f}\omega^{cd}{}_{h}\,\omega_{b}{}^{gh}\,$ $-\tfrac{1}{32}D_{c}\tilde\Lambda_{de}\,D^{a}D_{f}\omega^{ce}{}_{g}\,\omega_{b}{}^{g}{}_{h}\,\omega^{fdh}\,$ $-\tfrac{3}{32}\omega_{bcd}\,\omega_{ef}{}^{d}\,D^{a}D_{g}\tilde\Lambda^{c}{}_{h}\,D^{e}\omega^{gfh}\,$ $+\tfrac{5}{32}\omega_{bcd}\,\omega_{ef}{}^{d}\,D^{a}D_{g}\tilde\Lambda^{c}{}_{h}\,D^{g}\omega^{efh}\,$ $-\tfrac{1}{32}\omega_{bcd}\,\omega_{ef}{}^{d}\,D^{a}\omega_{h}{}^{c}{}_{g}\,D^{h}D^{e}\tilde\Lambda^{gf}\,$ $+\tfrac{1}{32}\omega_{bcd}\,\omega_{ef}{}^{d}\,D^{a}\omega_{h}{}^{c}{}_{g}\,D^{e}D^{h}\tilde\Lambda^{fg}\,$ $+\tfrac{1}{16}\omega_{bcd}\,\omega_{ef}{}^{d}\,D^{a}\check\omega_{g}{}^{e}{}_{h}\,D^{h}D^{g}\tilde\Lambda^{fc}\,$ $+\tfrac{1}{16}\omega_{bcd}\,\omega_{ef}{}^{d}\,\check\omega_{g}{}^{e}{}_{h}\,D^{a}D^{h}D^{g}\tilde\Lambda^{fc}\,$ $+\tfrac{1}{16}\omega_{bcd}\,\omega_{ef}{}^{d}\,D^{a}D^{f}\tilde\Lambda_{gh}\,D^{c}\omega^{ehg}\,$ $-\tfrac{1}{32}\omega_{bcd}\,\omega_{ef}{}^{d}\,D^{a}D^{c}\tilde\Lambda_{gh}\,D^{f}\omega^{ehg}\,$ $-\tfrac{1}{32}\omega_{bcd}\,\omega_{ef}{}^{d}\,D^{e}\omega_{g}{}^{c}{}_{h}\,D^{a}D^{g}\tilde\Lambda^{hf}\,$ $+\tfrac{1}{4}\omega_{bcd}\,\omega_{ef}{}^{d}\,D^{a}D_{g}\tilde\Lambda^{f}{}_{h}\,D^{g}\omega^{ehc}\,$ $+\tfrac{1}{32}\omega_{bcd}\,\omega_{ef}{}^{d}\,D^{a}\omega_{g}{}^{f}{}_{h}\,D^{e}D^{g}\tilde\Lambda^{hc}\,$ $+\tfrac{1}{16}D^{a}D_{c}\tilde\Lambda_{de}\,\omega_{fgh}\,\omega^{ceh}\,D_{b}\omega^{fgd}\,$ $-\tfrac{1}{8}D^{a}D_{c}\tilde\Lambda_{de}\,\omega_{fgh}\,\omega^{ceh}\,D^{f}\omega_{b}{}^{gd}\,$ $+\tfrac{1}{128}D^{a}D_{c}\tilde\Lambda_{de}\,\omega_{fgh}\,\omega^{cgh}\,D_{b}\omega^{fed}\,$ $-\tfrac{1}{64}D^{a}D_{c}\tilde\Lambda_{de}\,\omega_{fgh}\,\omega^{cgh}\,D^{f}\omega_{b}{}^{ed}\,$ $-\tfrac{1}{32}D^{a}D_{c}\tilde\Lambda_{de}\,D^{d}\omega_{bfg}\,\omega_{h}{}^{gf}\,\check\omega^{ech}\,$ $+\tfrac{1}{8}D^{a}D_{c}\tilde\Lambda_{de}\,D_{f}\omega^{c}{}_{g}{}^{d}\,\omega_{h}{}^{eg}\,\check\omega^{f}{}_{b}{}^{h}\,$ $-\tfrac{1}{16}D^{a}D_{c}\tilde\Lambda_{de}\,D_{f}\omega_{bg}{}^{d}\,\omega_{h}{}^{eg}\,\check\omega^{fch}\,$ $-\tfrac{1}{32}D^{a}D_{c}\tilde\Lambda_{de}\,D^{e}\omega^{c}{}_{fg}\,\omega_{h}{}^{gf}\,\check\omega^{d}{}_{b}{}^{h}\,$ $+\tfrac{1}{32}D^{a}D_{c}\tilde\Lambda_{de}\,\omega_{f}{}^{ed}\,\check\omega_{gh}{}^{f}\,D_{b}\omega^{hcg}\,$ $-\tfrac{1}{16}D^{a}D_{c}\tilde\Lambda_{de}\,\omega_{f}{}^{ed}\,\check\omega_{gh}{}^{f}\,D^{h}\omega_{b}{}^{cg}\,$ $+\tfrac{1}{6}D^{a}D_{c}\tilde\Lambda_{de}\,\check\omega_{bfg}\,D^{c}\omega^{fe}{}_{h}\,\omega^{gdh}\,$ $+\tfrac{1}{12}D^{a}D_{c}\tilde\Lambda_{de}\,\omega_{bfg}\,D^{c}\omega^{fe}{}_{h}\,\omega^{gdh}\,$ $+\tfrac{1}{6}D^{a}D_{c}\tilde\Lambda_{de}\,\check\omega_{fgb}\,D^{c}\omega^{fe}{}_{h}\,\omega^{gdh}\,$ $+\tfrac{1}{12}D^{a}D_{c}\tilde\Lambda_{de}\,\omega_{fgb}\,D^{c}\omega^{fe}{}_{h}\,\omega^{gdh}\,$ $+\tfrac{1}{6}D^{a}D_{c}\tilde\Lambda_{de}\,\check\omega_{gbf}\,D^{c}\omega^{fe}{}_{h}\,\omega^{gdh}\,$ $+\tfrac{1}{12}D^{a}D_{c}\tilde\Lambda_{de}\,\omega_{gbf}\,D^{c}\omega^{fe}{}_{h}\,\omega^{gdh}\,$ $-\tfrac{1}{24}D^{a}D_{c}\tilde\Lambda_{de}\,\check\omega_{bfg}\,D_{h}\omega^{ged}\,\omega^{fch}\,$ $-\tfrac{1}{48}D^{a}D_{c}\tilde\Lambda_{de}\,\omega_{bfg}\,D_{h}\omega^{ged}\,\omega^{fch}\,$ $-\tfrac{1}{24}D^{a}D_{c}\tilde\Lambda_{de}\,\check\omega_{fgb}\,D_{h}\omega^{ged}\,\omega^{fch}\,$ $-\tfrac{1}{48}D^{a}D_{c}\tilde\Lambda_{de}\,\omega_{fgb}\,D_{h}\omega^{ged}\,\omega^{fch}\,$ $-\tfrac{1}{24}D^{a}D_{c}\tilde\Lambda_{de}\,\check\omega_{gbf}\,D_{h}\omega^{ged}\,\omega^{fch}\,$ $-\tfrac{1}{48}D^{a}D_{c}\tilde\Lambda_{de}\,\omega_{gbf}\,D_{h}\omega^{ged}\,\omega^{fch}\,$ $+\tfrac{1}{12}D^{a}D_{c}\tilde\Lambda_{de}\,D^{c}\check\omega_{bfg}\,\omega^{fe}{}_{h}\,\omega^{gdh}\,$ $+\tfrac{1}{24}D^{a}D_{c}\tilde\Lambda_{de}\,D^{c}\omega_{bfg}\,\omega^{fe}{}_{h}\,\omega^{gdh}\,$ $+\tfrac{1}{6}D^{a}D_{c}\tilde\Lambda_{de}\,D^{c}\check\omega_{fgb}\,\omega^{fe}{}_{h}\,\omega^{gdh}\,$ $+\tfrac{1}{12}D^{a}D_{c}\tilde\Lambda_{de}\,D^{c}\omega_{fgb}\,\omega^{fe}{}_{h}\,\omega^{gdh}\,$ $+\tfrac{1}{16}D^{a}\omega_{ecd}\,\omega_{fg}{}^{c}\,\check\omega_{hb}{}^{f}\,D^{h}D^{e}\tilde\Lambda^{dg}\,$ $+\tfrac{1}{16}D^{a}\omega_{ecd}\,\omega_{fg}{}^{c}\,\check\omega_{hb}{}^{f}\,D^{e}D^{h}\tilde\Lambda^{dg}\,$ $+\tfrac{1}{64}D^{a}\omega_{ecd}\,D_{f}\tilde\Lambda^{dc}\,D^{f}\omega_{bgh}\,\omega^{egh}\,$ $-\tfrac{1}{32}D^{a}\omega_{ecd}\,D^{e}D^{c}\tilde\Lambda_{fg}\,\omega_{h}{}^{gf}\,\check\omega^{d}{}_{b}{}^{h}\,$ $-\tfrac{1}{32}D^{a}\omega_{ecd}\,D_{f}D_{g}\tilde\Lambda^{dc}\,\omega_{b}{}^{g}{}_{h}\,\check\omega^{hef}\,$ $-\tfrac{1}{16}\check\omega_{cbd}\,\omega^{d}{}_{ef}\,\omega_{gh}{}^{f}\,D^{a}D^{c}D^{g}\tilde\Lambda^{he}\,$ $-\tfrac{1}{16}\check\omega_{cbd}\,\omega^{d}{}_{ef}\,\omega_{gh}{}^{f}\,D^{a}D^{g}D^{c}\tilde\Lambda^{he}\,$ $-\tfrac{1}{16}\check\omega_{cbd}\,D^{a}D^{c}D_{e}\tilde\Lambda_{fg}\,\omega_{h}{}^{gf}\,\check\omega^{edh}\,$ $+\tfrac{1}{16}\check\omega_{cde}\,D^{e}D^{c}\tilde\Lambda_{fg}\,D^{a}\omega^{df}{}_{h}\,\omega_{b}{}^{gh}\,$ $-\tfrac{1}{32}\omega_{bcd}\,D^{a}D_{e}D^{d}\tilde\Lambda_{fg}\,\omega_{h}{}^{gf}\,\check\omega^{ceh}\,$
\end{flushleft}

\paragraph*{Terms with 4 connections and 2 derivatives (194 terms).}\nopagebreak
\begin{flushleft}\scriptsize
$\tfrac{1}{12}D^{a}\tilde\Lambda_{cd}\,\omega_{e}{}^{d}{}_{f}\,\omega_{gh}{}^{f}\,D^{e}\check\omega_{bi}{}^{g}\,\omega^{ihc}\,$ $+\tfrac{1}{24}D^{a}\tilde\Lambda_{cd}\,\omega_{e}{}^{d}{}_{f}\,\omega_{gh}{}^{f}\,D^{e}\omega_{bi}{}^{g}\,\omega^{ihc}\,$ $+\tfrac{1}{12}D^{a}\tilde\Lambda_{cd}\,\omega_{e}{}^{d}{}_{f}\,\omega_{gh}{}^{f}\,D^{e}\check\omega_{i}{}^{g}{}_{b}\,\omega^{ihc}\,$ $+\tfrac{1}{24}D^{a}\tilde\Lambda_{cd}\,\omega_{e}{}^{d}{}_{f}\,\omega_{gh}{}^{f}\,D^{e}\omega_{i}{}^{g}{}_{b}\,\omega^{ihc}\,$ $+\tfrac{1}{12}D^{a}\tilde\Lambda_{cd}\,\omega_{e}{}^{d}{}_{f}\,\omega_{gh}{}^{f}\,D^{e}\check\omega^{g}{}_{bi}\,\omega^{ihc}\,$ $+\tfrac{1}{24}D^{a}\tilde\Lambda_{cd}\,\omega_{e}{}^{d}{}_{f}\,\omega_{gh}{}^{f}\,D^{e}\omega^{g}{}_{bi}\,\omega^{ihc}\,$ $-\tfrac{1}{12}D^{a}\tilde\Lambda_{cd}\,\omega_{e}{}^{d}{}_{f}\,\omega_{gh}{}^{f}\,D^{g}\omega_{i}{}^{hc}\,\check\omega_{b}{}^{ei}\,$ $-\tfrac{1}{24}D^{a}\tilde\Lambda_{cd}\,\omega_{e}{}^{d}{}_{f}\,\omega_{gh}{}^{f}\,D^{g}\omega_{i}{}^{hc}\,\omega_{b}{}^{ei}\,$ $-\tfrac{1}{12}D^{a}\tilde\Lambda_{cd}\,\omega_{e}{}^{d}{}_{f}\,\omega_{gh}{}^{f}\,D^{g}\omega_{i}{}^{hc}\,\check\omega^{ei}{}_{b}\,$ $-\tfrac{1}{24}D^{a}\tilde\Lambda_{cd}\,\omega_{e}{}^{d}{}_{f}\,\omega_{gh}{}^{f}\,D^{g}\omega_{i}{}^{hc}\,\omega^{ei}{}_{b}\,$ $-\tfrac{1}{12}D^{a}\tilde\Lambda_{cd}\,\omega_{e}{}^{d}{}_{f}\,\omega_{gh}{}^{f}\,D^{g}\omega_{i}{}^{hc}\,\check\omega^{i}{}_{b}{}^{e}\,$ $-\tfrac{1}{24}D^{a}\tilde\Lambda_{cd}\,\omega_{e}{}^{d}{}_{f}\,\omega_{gh}{}^{f}\,D^{g}\omega_{i}{}^{hc}\,\omega^{i}{}_{b}{}^{e}\,$ $-\tfrac{1}{12}D^{a}\tilde\Lambda_{cd}\,\omega_{e}{}^{d}{}_{f}\,\omega_{gh}{}^{f}\,D^{e}\omega_{i}{}^{hc}\,\check\omega_{b}{}^{gi}\,$ $-\tfrac{1}{24}D^{a}\tilde\Lambda_{cd}\,\omega_{e}{}^{d}{}_{f}\,\omega_{gh}{}^{f}\,D^{e}\omega_{i}{}^{hc}\,\omega_{b}{}^{gi}\,$ $-\tfrac{1}{12}D^{a}\tilde\Lambda_{cd}\,\omega_{e}{}^{d}{}_{f}\,\omega_{gh}{}^{f}\,D^{e}\omega_{i}{}^{hc}\,\check\omega^{gi}{}_{b}\,$ $-\tfrac{1}{24}D^{a}\tilde\Lambda_{cd}\,\omega_{e}{}^{d}{}_{f}\,\omega_{gh}{}^{f}\,D^{e}\omega_{i}{}^{hc}\,\omega^{gi}{}_{b}\,$ $-\tfrac{1}{12}D^{a}\tilde\Lambda_{cd}\,\omega_{e}{}^{d}{}_{f}\,\omega_{gh}{}^{f}\,D^{e}\omega_{i}{}^{hc}\,\check\omega^{i}{}_{b}{}^{g}\,$ $-\tfrac{1}{24}D^{a}\tilde\Lambda_{cd}\,\omega_{e}{}^{d}{}_{f}\,\omega_{gh}{}^{f}\,D^{e}\omega_{i}{}^{hc}\,\omega^{i}{}_{b}{}^{g}\,$ $+\tfrac{1}{8}D^{a}\tilde\Lambda_{cd}\,\omega_{e}{}^{d}{}_{f}\,\omega_{gh}{}^{f}\,D^{e}\omega_{b}{}^{h}{}_{i}\,\omega^{gci}\,$ $+\tfrac{1}{8}D^{a}\tilde\Lambda_{cd}\,\omega_{e}{}^{d}{}_{f}\,\omega_{gh}{}^{f}\,D^{e}\omega^{gc}{}_{i}\,\omega_{b}{}^{hi}\,$ $+\tfrac{1}{16}D^{a}\tilde\Lambda_{cd}\,\omega_{e}{}^{d}{}_{f}\,\omega_{gh}{}^{f}\,D_{b}\omega^{ec}{}_{i}\,\omega^{ghi}\,$ $-\tfrac{1}{8}D^{a}\tilde\Lambda_{cd}\,\omega_{e}{}^{d}{}_{f}\,\omega_{gh}{}^{f}\,D^{e}\omega_{b}{}^{c}{}_{i}\,\omega^{ghi}\,$ $+\tfrac{1}{12}D^{a}\tilde\Lambda_{cd}\,\omega_{e}{}^{d}{}_{f}\,\omega_{gh}{}^{f}\,D_{b}\omega_{i}{}^{hc}\,\check\omega^{egi}\,$ $+\tfrac{1}{24}D^{a}\tilde\Lambda_{cd}\,\omega_{e}{}^{d}{}_{f}\,\omega_{gh}{}^{f}\,D_{b}\omega_{i}{}^{hc}\,\omega^{egi}\,$ $+\tfrac{1}{12}D^{a}\tilde\Lambda_{cd}\,\omega_{e}{}^{d}{}_{f}\,\omega_{gh}{}^{f}\,D_{b}\omega_{i}{}^{hc}\,\check\omega^{gie}\,$ $+\tfrac{1}{24}D^{a}\tilde\Lambda_{cd}\,\omega_{e}{}^{d}{}_{f}\,\omega_{gh}{}^{f}\,D_{b}\omega_{i}{}^{hc}\,\omega^{gie}\,$ $+\tfrac{1}{12}D^{a}\tilde\Lambda_{cd}\,\omega_{e}{}^{d}{}_{f}\,\omega_{gh}{}^{f}\,D_{b}\omega_{i}{}^{hc}\,\check\omega^{ieg}\,$ $+\tfrac{1}{24}D^{a}\tilde\Lambda_{cd}\,\omega_{e}{}^{d}{}_{f}\,\omega_{gh}{}^{f}\,D_{b}\omega_{i}{}^{hc}\,\omega^{ieg}\,$ $-\tfrac{1}{8}D^{a}\tilde\Lambda_{cd}\,\omega_{f}{}^{d}{}_{e}\,\omega_{h}{}^{c}{}_{g}\,D^{f}\omega_{b}{}^{e}{}_{i}\,\omega^{hgi}\,$ $-\tfrac{1}{32}D^{a}\tilde\Lambda_{cd}\,\omega_{f}{}^{d}{}_{e}\,\omega_{h}{}^{c}{}_{g}\,D_{b}\omega^{hg}{}_{i}\,\omega^{fei}\,$ $+\tfrac{1}{32}D^{a}\tilde\Lambda_{cd}\,\omega_{f}{}^{d}{}_{e}\,D^{c}\omega_{bgh}\,\omega_{i}{}^{hg}\,\check\omega^{efi}\,$ $+\tfrac{1}{8}D^{a}\tilde\Lambda_{cd}\,\omega_{f}{}^{d}{}_{e}\,D_{g}\omega^{fe}{}_{h}\,\omega_{i}{}^{hc}\,\check\omega^{g}{}_{b}{}^{i}\,$ $-\tfrac{1}{16}D^{a}\tilde\Lambda_{cd}\,\omega_{f}{}^{d}{}_{e}\,D^{c}\omega^{f}{}_{gh}\,\omega_{i}{}^{hg}\,\check\omega^{e}{}_{b}{}^{i}\,$ $+\tfrac{1}{32}D^{a}\tilde\Lambda_{cd}\,\omega_{f}{}^{d}{}_{e}\,D^{e}\omega^{f}{}_{gh}\,\omega_{i}{}^{hg}\,\check\omega^{c}{}_{b}{}^{i}\,$ $+\tfrac{1}{8}D^{a}\tilde\Lambda_{cd}\,\omega_{f}{}^{d}{}_{e}\,D_{g}\omega_{bh}{}^{c}\,\omega^{gh}{}_{i}\,\omega^{fei}\,$ $-\tfrac{3}{32}D^{a}\tilde\Lambda_{cd}\,\omega_{f}{}^{d}{}_{e}\,D_{b}\omega_{gh}{}^{c}\,\omega^{fe}{}_{i}\,\omega^{ghi}\,$ $+\tfrac{1}{16}D^{a}\tilde\Lambda_{cd}\,\omega_{efg}\,\omega_{h}{}^{cg}\,D^{e}\omega^{hf}{}_{i}\,\omega_{b}{}^{di}\,$ $+\tfrac{1}{32}D^{a}\tilde\Lambda_{cd}\,\omega_{efg}\,\omega_{h}{}^{cg}\,D^{h}\omega^{ef}{}_{i}\,\omega_{b}{}^{di}\,$ $+\tfrac{1}{8}D^{a}\tilde\Lambda_{cd}\,\omega_{efg}\,\omega_{h}{}^{cg}\,D_{b}\omega^{ed}{}_{i}\,\omega^{hfi}\,$ $-\tfrac{1}{8}D^{a}\tilde\Lambda_{cd}\,\omega_{efg}\,\omega_{h}{}^{cg}\,D^{e}\omega_{b}{}^{d}{}_{i}\,\omega^{hfi}\,$ $+\tfrac{1}{16}D^{a}\tilde\Lambda_{cd}\,\omega_{efg}\,\omega_{h}{}^{cg}\,D_{b}\omega^{ef}{}_{i}\,\omega^{hdi}\,$ $-\tfrac{1}{8}D^{a}\tilde\Lambda_{cd}\,\omega_{efg}\,\omega_{h}{}^{cg}\,D^{e}\omega_{b}{}^{f}{}_{i}\,\omega^{hdi}\,$ $+\tfrac{1}{32}D^{a}\tilde\Lambda_{cd}\,\omega_{efg}\,\check\omega^{c}{}_{h}{}^{e}\,D_{b}\check\omega^{dh}{}_{i}\,\omega^{igf}\,$ $-\tfrac{1}{16}D^{a}\tilde\Lambda_{cd}\,\omega_{efg}\,\check\omega^{c}{}_{h}{}^{e}\,D^{h}\check\omega^{d}{}_{bi}\,\omega^{igf}\,$ $-\tfrac{1}{16}D^{a}\tilde\Lambda_{cd}\,\omega_{efg}\,\check\omega^{c}{}_{h}{}^{e}\,D^{h}\omega_{i}{}^{gf}\,\check\omega^{d}{}_{b}{}^{i}\,$ $+\tfrac{1}{32}D^{a}\tilde\Lambda_{cd}\,\omega_{efg}\,\check\omega^{c}{}_{h}{}^{e}\,D_{b}\omega_{i}{}^{gf}\,\check\omega^{dhi}\,$ $+\tfrac{1}{24}D^{a}\tilde\Lambda_{cd}\,\omega_{efg}\,\check\omega^{c}{}_{h}{}^{e}\,\check\omega_{b}{}^{h}{}_{i}\,D^{d}\omega^{igf}\,$ $+\tfrac{1}{48}D^{a}\tilde\Lambda_{cd}\,\omega_{efg}\,\check\omega^{c}{}_{h}{}^{e}\,\omega_{b}{}^{h}{}_{i}\,D^{d}\omega^{igf}\,$ $+\tfrac{1}{24}D^{a}\tilde\Lambda_{cd}\,\omega_{efg}\,\check\omega^{c}{}_{h}{}^{e}\,\check\omega^{h}{}_{ib}\,D^{d}\omega^{igf}\,$ $+\tfrac{1}{48}D^{a}\tilde\Lambda_{cd}\,\omega_{efg}\,\check\omega^{c}{}_{h}{}^{e}\,\omega^{h}{}_{ib}\,D^{d}\omega^{igf}\,$ $+\tfrac{1}{24}D^{a}\tilde\Lambda_{cd}\,\omega_{efg}\,\check\omega^{c}{}_{h}{}^{e}\,\check\omega_{ib}{}^{h}\,D^{d}\omega^{igf}\,$ $+\tfrac{1}{48}D^{a}\tilde\Lambda_{cd}\,\omega_{efg}\,\check\omega^{c}{}_{h}{}^{e}\,\omega_{ib}{}^{h}\,D^{d}\omega^{igf}\,$ $-\tfrac{1}{8}D^{a}\tilde\Lambda_{cd}\,\omega_{ef}{}^{c}\,\check\omega_{gh}{}^{e}\,D^{h}\omega_{i}{}^{df}\,\check\omega^{g}{}_{b}{}^{i}\,$ $+\tfrac{1}{16}D^{a}\tilde\Lambda_{cd}\,\omega_{ef}{}^{c}\,\check\omega_{gh}{}^{e}\,D_{b}\omega_{i}{}^{df}\,\check\omega^{ghi}\,$ $-\tfrac{1}{16}D^{a}\tilde\Lambda_{cd}\,\omega_{ef}{}^{c}\,\check\omega_{gh}{}^{e}\,D^{g}\omega^{hf}{}_{i}\,\omega_{b}{}^{di}\,$ $+\tfrac{1}{8}D^{a}\tilde\Lambda_{cd}\,\omega_{ef}{}^{c}\,\check\omega_{gh}{}^{e}\,D_{i}\omega^{hdf}\,\omega_{b}{}^{gi}\,$ $+\tfrac{1}{12}D^{a}\tilde\Lambda_{cd}\,\omega_{ef}{}^{c}\,\check\omega_{gh}{}^{e}\,\check\omega_{b}{}^{h}{}_{i}\,D^{g}\omega^{idf}\,$ $+\tfrac{1}{24}D^{a}\tilde\Lambda_{cd}\,\omega_{ef}{}^{c}\,\check\omega_{gh}{}^{e}\,\omega_{b}{}^{h}{}_{i}\,D^{g}\omega^{idf}\,$ $+\tfrac{1}{12}D^{a}\tilde\Lambda_{cd}\,\omega_{ef}{}^{c}\,\check\omega_{gh}{}^{e}\,\check\omega^{h}{}_{ib}\,D^{g}\omega^{idf}\,$ $+\tfrac{1}{24}D^{a}\tilde\Lambda_{cd}\,\omega_{ef}{}^{c}\,\check\omega_{gh}{}^{e}\,\omega^{h}{}_{ib}\,D^{g}\omega^{idf}\,$ $+\tfrac{1}{12}D^{a}\tilde\Lambda_{cd}\,\omega_{ef}{}^{c}\,\check\omega_{gh}{}^{e}\,\check\omega_{ib}{}^{h}\,D^{g}\omega^{idf}\,$ $+\tfrac{1}{24}D^{a}\tilde\Lambda_{cd}\,\omega_{ef}{}^{c}\,\check\omega_{gh}{}^{e}\,\omega_{ib}{}^{h}\,D^{g}\omega^{idf}\,$ $+\tfrac{5}{32}D^{a}\tilde\Lambda_{cd}\,\omega_{b}{}^{d}{}_{e}\,\omega_{fg}{}^{e}\,\omega_{i}{}^{c}{}_{h}\,D^{i}\omega^{fgh}\,$ $-\tfrac{3}{32}D^{a}\tilde\Lambda_{cd}\,\omega_{b}{}^{d}{}_{e}\,\omega_{fg}{}^{e}\,\omega_{i}{}^{c}{}_{h}\,D^{f}\omega^{igh}\,$ $+\tfrac{1}{16}D^{a}\tilde\Lambda_{cd}\,\omega_{b}{}^{d}{}_{e}\,\omega_{fg}{}^{e}\,\omega_{i}{}^{g}{}_{h}\,D^{i}\omega^{fhc}\,$ $-\tfrac{1}{32}D^{a}\tilde\Lambda_{cd}\,\omega_{b}{}^{d}{}_{e}\,\omega_{fg}{}^{e}\,\omega_{i}{}^{g}{}_{h}\,D^{f}\omega^{ihc}\,$ $+\tfrac{1}{16}D^{a}\tilde\Lambda_{cd}\,\omega_{b}{}^{d}{}_{e}\,\omega_{fg}{}^{e}\,\check\omega_{h}{}^{f}{}_{i}\,D^{h}\omega^{igc}\,$ $-\tfrac{1}{16}D^{a}\tilde\Lambda_{cd}\,\omega_{e}{}^{c}{}_{f}\,\omega_{g}{}^{df}\,\check\omega_{h}{}^{e}{}_{i}\,D_{b}\check\omega^{hgi}\,$ $+\tfrac{1}{8}D^{a}\tilde\Lambda_{cd}\,\omega_{e}{}^{c}{}_{f}\,\omega_{g}{}^{df}\,\check\omega_{h}{}^{e}{}_{i}\,D^{i}\check\omega^{hg}{}_{b}\,$ $-\tfrac{1}{128}D^{a}\tilde\Lambda_{cd}\,\omega_{e}{}^{c}{}_{f}\,\omega_{g}{}^{df}\,D_{b}\omega^{e}{}_{hi}\,\omega^{ghi}\,$ $+\tfrac{1}{32}D^{a}\tilde\Lambda_{cd}\,\omega_{e}{}^{c}{}_{f}\,\omega_{g}{}^{df}\,D^{e}\omega_{bhi}\,\omega^{ghi}\,$ $+\tfrac{1}{8}D^{a}\tilde\Lambda_{cd}\,\omega_{gef}\,\omega_{b}{}^{f}{}_{h}\,\omega_{i}{}^{ch}\,D^{g}\omega^{ide}\,$ $-\tfrac{1}{8}D^{a}\tilde\Lambda_{cd}\,\omega_{gef}\,\omega_{b}{}^{f}{}_{h}\,\omega_{i}{}^{ch}\,D^{i}\omega^{gde}\,$ $+\tfrac{1}{16}D^{a}\tilde\Lambda_{cd}\,\omega_{gef}\,D^{e}\omega^{gd}{}_{h}\,\omega_{i}{}^{hc}\,\check\omega^{f}{}_{b}{}^{i}\,$ $+\tfrac{1}{8}D^{a}\tilde\Lambda_{cd}\,D_{e}\omega_{g}{}^{c}{}_{f}\,\check\omega^{e}{}_{hb}\,\omega^{hf}{}_{i}\,\omega^{gdi}\,$ $+\tfrac{1}{8}D^{a}\tilde\Lambda_{cd}\,D_{e}\omega_{g}{}^{c}{}_{f}\,\check\omega^{e}{}_{h}{}^{g}\,\omega_{b}{}^{f}{}_{i}\,\omega^{hdi}\,$ $-\tfrac{1}{16}D^{a}\tilde\Lambda_{cd}\,D^{d}\omega_{gef}\,\check\omega^{c}{}_{hb}\,\omega^{hf}{}_{i}\,\omega^{gei}\,$ $+\tfrac{1}{32}D^{a}\tilde\Lambda_{cd}\,D^{d}\omega_{gef}\,\omega_{bh}{}^{c}\,\omega_{i}{}^{fe}\,\check\omega^{hgi}\,$ $+\tfrac{3}{128}D^{a}\tilde\Lambda_{cd}\,\omega_{efg}\,\omega_{h}{}^{fg}\,D_{b}\omega^{ec}{}_{i}\,\omega^{hdi}\,$ $+\tfrac{1}{32}D^{a}\tilde\Lambda_{cd}\,\omega_{efg}\,\omega_{h}{}^{fg}\,D^{e}\omega_{b}{}^{d}{}_{i}\,\omega^{hci}\,$ $-\tfrac{1}{4}D^{a}\tilde\Lambda_{cd}\,\omega_{f}{}^{c}{}_{e}\,D^{f}\omega_{gh}{}^{e}\,\omega_{b}{}^{h}{}_{i}\,\omega^{gdi}\,$ $-\tfrac{1}{6}D^{a}\tilde\Lambda_{cd}\,\omega_{f}{}^{c}{}_{e}\,\check\omega_{bgh}\,D^{f}\omega^{he}{}_{i}\,\omega^{gdi}\,$ $-\tfrac{1}{12}D^{a}\tilde\Lambda_{cd}\,\omega_{f}{}^{c}{}_{e}\,\omega_{bgh}\,D^{f}\omega^{he}{}_{i}\,\omega^{gdi}\,$ $-\tfrac{1}{6}D^{a}\tilde\Lambda_{cd}\,\omega_{f}{}^{c}{}_{e}\,\check\omega_{ghb}\,D^{f}\omega^{he}{}_{i}\,\omega^{gdi}\,$ $-\tfrac{1}{12}D^{a}\tilde\Lambda_{cd}\,\omega_{f}{}^{c}{}_{e}\,\omega_{ghb}\,D^{f}\omega^{he}{}_{i}\,\omega^{gdi}\,$ $-\tfrac{1}{6}D^{a}\tilde\Lambda_{cd}\,\omega_{f}{}^{c}{}_{e}\,\check\omega_{hbg}\,D^{f}\omega^{he}{}_{i}\,\omega^{gdi}\,$ $-\tfrac{1}{12}D^{a}\tilde\Lambda_{cd}\,\omega_{f}{}^{c}{}_{e}\,\omega_{hbg}\,D^{f}\omega^{he}{}_{i}\,\omega^{gdi}\,$ $-\tfrac{1}{16}D^{a}\tilde\Lambda_{cd}\,\check\omega^{d}{}_{ef}\,D^{c}\omega_{bgh}\,\omega^{fh}{}_{i}\,\omega^{egi}\,$ $+\tfrac{1}{8}D^{a}\tilde\Lambda_{cd}\,\omega_{bef}\,\omega_{gh}{}^{f}\,D^{d}\omega_{i}{}^{eh}\,\check\omega^{cgi}\,$ $-\tfrac{1}{16}D^{a}\tilde\Lambda_{cd}\,\omega_{e}{}^{d}{}_{f}\,\check\omega^{c}{}_{g}{}^{e}\,D^{f}\omega_{bhi}\,\omega^{ghi}\,$ $+\tfrac{1}{16}D^{a}\tilde\Lambda_{cd}\,\omega_{e}{}^{d}{}_{f}\,\check\omega_{gh}{}^{e}\,D_{i}\omega_{b}{}^{fc}\,\omega^{hgi}\,$ $-\tfrac{1}{32}D^{a}\tilde\Lambda_{cd}\,\omega_{efg}\,\check\omega^{d}{}_{h}{}^{e}\,D_{i}\omega^{hgf}\,\omega_{b}{}^{ci}\,$ $+\tfrac{1}{12}D^{a}\tilde\Lambda_{cd}\,\check\omega_{efg}\,D^{e}\omega_{bh}{}^{c}\,\omega^{fh}{}_{i}\,\omega^{gdi}\,$ $+\tfrac{1}{24}D^{a}\tilde\Lambda_{cd}\,\omega_{efg}\,D^{e}\omega_{bh}{}^{c}\,\omega^{fh}{}_{i}\,\omega^{gdi}\,$ $+\tfrac{1}{12}D^{a}\tilde\Lambda_{cd}\,\check\omega_{fge}\,D^{e}\omega_{bh}{}^{c}\,\omega^{fh}{}_{i}\,\omega^{gdi}\,$ $+\tfrac{1}{24}D^{a}\tilde\Lambda_{cd}\,\omega_{fge}\,D^{e}\omega_{bh}{}^{c}\,\omega^{fh}{}_{i}\,\omega^{gdi}\,$ $+\tfrac{1}{12}D^{a}\tilde\Lambda_{cd}\,\check\omega_{gef}\,D^{e}\omega_{bh}{}^{c}\,\omega^{fh}{}_{i}\,\omega^{gdi}\,$ $+\tfrac{1}{24}D^{a}\tilde\Lambda_{cd}\,\omega_{gef}\,D^{e}\omega_{bh}{}^{c}\,\omega^{fh}{}_{i}\,\omega^{gdi}\,$ $+\tfrac{1}{24}D_{c}\tilde\Lambda_{de}\,\omega_{b}{}^{e}{}_{f}\,\omega_{gh}{}^{f}\,D^{a}\check\omega^{c}{}_{i}{}^{g}\,\omega^{ihd}\,$ $+\tfrac{1}{48}D_{c}\tilde\Lambda_{de}\,\omega_{b}{}^{e}{}_{f}\,\omega_{gh}{}^{f}\,D^{a}\omega^{c}{}_{i}{}^{g}\,\omega^{ihd}\,$ $+\tfrac{1}{24}D_{c}\tilde\Lambda_{de}\,\omega_{b}{}^{e}{}_{f}\,\omega_{gh}{}^{f}\,D^{a}\check\omega_{i}{}^{gc}\,\omega^{ihd}\,$ $+\tfrac{1}{48}D_{c}\tilde\Lambda_{de}\,\omega_{b}{}^{e}{}_{f}\,\omega_{gh}{}^{f}\,D^{a}\omega_{i}{}^{gc}\,\omega^{ihd}\,$ $+\tfrac{1}{24}D_{c}\tilde\Lambda_{de}\,\omega_{b}{}^{e}{}_{f}\,\omega_{gh}{}^{f}\,D^{a}\check\omega^{gc}{}_{i}\,\omega^{ihd}\,$ $+\tfrac{1}{48}D_{c}\tilde\Lambda_{de}\,\omega_{b}{}^{e}{}_{f}\,\omega_{gh}{}^{f}\,D^{a}\omega^{gc}{}_{i}\,\omega^{ihd}\,$ $-\tfrac{3}{32}D_{c}\tilde\Lambda_{de}\,\omega_{b}{}^{e}{}_{f}\,\omega_{gh}{}^{f}\,D^{a}\omega^{cd}{}_{i}\,\omega^{ghi}\,$ $+\tfrac{1}{16}D_{c}\tilde\Lambda_{de}\,\omega_{b}{}^{e}{}_{f}\,\omega_{gh}{}^{f}\,D^{a}\omega^{ch}{}_{i}\,\omega^{gdi}\,$ $-\tfrac{1}{32}D_{c}\tilde\Lambda_{de}\,\omega_{b}{}^{e}{}_{f}\,\omega_{gh}{}^{f}\,D^{a}\omega^{gh}{}_{i}\,\omega^{cdi}\,$ $+\tfrac{1}{16}D_{c}\tilde\Lambda_{de}\,\omega_{b}{}^{e}{}_{f}\,\omega_{gh}{}^{f}\,D^{a}\omega^{gd}{}_{i}\,\omega^{chi}\,$ $+\tfrac{1}{24}D_{c}\tilde\Lambda_{de}\,\omega_{b}{}^{e}{}_{f}\,\omega_{gh}{}^{f}\,\check\omega^{c}{}_{i}{}^{g}\,D^{a}\omega^{ihd}\,$ $+\tfrac{1}{48}D_{c}\tilde\Lambda_{de}\,\omega_{b}{}^{e}{}_{f}\,\omega_{gh}{}^{f}\,\omega^{c}{}_{i}{}^{g}\,D^{a}\omega^{ihd}\,$ $+\tfrac{1}{24}D_{c}\tilde\Lambda_{de}\,\omega_{b}{}^{e}{}_{f}\,\omega_{gh}{}^{f}\,\check\omega_{i}{}^{gc}\,D^{a}\omega^{ihd}\,$ $+\tfrac{1}{48}D_{c}\tilde\Lambda_{de}\,\omega_{b}{}^{e}{}_{f}\,\omega_{gh}{}^{f}\,\omega_{i}{}^{gc}\,D^{a}\omega^{ihd}\,$ $+\tfrac{1}{24}D_{c}\tilde\Lambda_{de}\,\omega_{b}{}^{e}{}_{f}\,\omega_{gh}{}^{f}\,\check\omega^{gc}{}_{i}\,D^{a}\omega^{ihd}\,$ $+\tfrac{1}{48}D_{c}\tilde\Lambda_{de}\,\omega_{b}{}^{e}{}_{f}\,\omega_{gh}{}^{f}\,\omega^{gc}{}_{i}\,D^{a}\omega^{ihd}\,$ $-\tfrac{1}{128}D_{c}\tilde\Lambda_{de}\,\omega_{hfg}\,D^{a}\omega^{hed}\,\omega_{b}{}^{g}{}_{i}\,\omega^{cfi}\,$ $+\tfrac{1}{32}D_{c}\tilde\Lambda_{de}\,\omega_{hfg}\,D^{a}\check\omega^{ehc}\,\omega_{i}{}^{gf}\,\check\omega^{d}{}_{b}{}^{i}\,$ $+\tfrac{1}{32}D_{c}\tilde\Lambda_{de}\,\omega_{hfg}\,\omega^{hgd}\,D^{a}\omega^{cf}{}_{i}\,\omega_{b}{}^{ei}\,$ $+\tfrac{1}{32}D_{c}\tilde\Lambda_{de}\,\omega_{hfg}\,D^{a}\omega^{hgd}\,\omega_{b}{}^{e}{}_{i}\,\omega^{cfi}\,$ $-\tfrac{1}{16}D_{c}\tilde\Lambda_{de}\,D^{a}\omega^{cd}{}_{f}\,\omega_{h}{}^{e}{}_{g}\,\omega_{b}{}^{f}{}_{i}\,\omega^{hgi}\,$ $+\tfrac{1}{8}D_{c}\tilde\Lambda_{de}\,D^{a}\omega^{cd}{}_{f}\,\omega_{h}{}^{e}{}_{g}\,\omega_{b}{}^{g}{}_{i}\,\omega^{hfi}\,$ $+\tfrac{1}{12}D_{c}\tilde\Lambda_{de}\,D^{a}\omega^{cd}{}_{f}\,\check\omega_{bgh}\,\omega^{ge}{}_{i}\,\omega^{hfi}\,$ $+\tfrac{1}{24}D_{c}\tilde\Lambda_{de}\,D^{a}\omega^{cd}{}_{f}\,\omega_{bgh}\,\omega^{ge}{}_{i}\,\omega^{hfi}\,$ $+\tfrac{1}{12}D_{c}\tilde\Lambda_{de}\,D^{a}\omega^{cd}{}_{f}\,\check\omega_{ghb}\,\omega^{ge}{}_{i}\,\omega^{hfi}\,$ $+\tfrac{1}{24}D_{c}\tilde\Lambda_{de}\,D^{a}\omega^{cd}{}_{f}\,\omega_{ghb}\,\omega^{ge}{}_{i}\,\omega^{hfi}\,$ $+\tfrac{1}{12}D_{c}\tilde\Lambda_{de}\,D^{a}\omega^{cd}{}_{f}\,\check\omega_{hbg}\,\omega^{ge}{}_{i}\,\omega^{hfi}\,$ $+\tfrac{1}{24}D_{c}\tilde\Lambda_{de}\,D^{a}\omega^{cd}{}_{f}\,\omega_{hbg}\,\omega^{ge}{}_{i}\,\omega^{hfi}\,$ $+\tfrac{1}{16}D_{c}\tilde\Lambda_{de}\,D^{a}\omega_{fgh}\,\omega_{b}{}^{eh}\,\omega^{cg}{}_{i}\,\omega^{fdi}\,$ $-\tfrac{1}{32}D_{c}\tilde\Lambda_{de}\,D^{a}\omega_{fgh}\,\omega_{b}{}^{eh}\,\omega^{fg}{}_{i}\,\omega^{cdi}\,$ $+\tfrac{1}{24}D_{c}\tilde\Lambda_{de}\,D^{a}\omega_{fgh}\,\omega_{b}{}^{eh}\,\check\omega^{c}{}_{i}{}^{f}\,\omega^{igd}\,$ $+\tfrac{1}{48}D_{c}\tilde\Lambda_{de}\,D^{a}\omega_{fgh}\,\omega_{b}{}^{eh}\,\omega^{c}{}_{i}{}^{f}\,\omega^{igd}\,$ $+\tfrac{1}{24}D_{c}\tilde\Lambda_{de}\,D^{a}\omega_{fgh}\,\omega_{b}{}^{eh}\,\check\omega_{i}{}^{fc}\,\omega^{igd}\,$ $+\tfrac{1}{48}D_{c}\tilde\Lambda_{de}\,D^{a}\omega_{fgh}\,\omega_{b}{}^{eh}\,\omega_{i}{}^{fc}\,\omega^{igd}\,$ $+\tfrac{1}{24}D_{c}\tilde\Lambda_{de}\,D^{a}\omega_{fgh}\,\omega_{b}{}^{eh}\,\check\omega^{fc}{}_{i}\,\omega^{igd}\,$ $+\tfrac{1}{48}D_{c}\tilde\Lambda_{de}\,D^{a}\omega_{fgh}\,\omega_{b}{}^{eh}\,\omega^{fc}{}_{i}\,\omega^{igd}\,$ $-\tfrac{1}{128}D_{c}\tilde\Lambda_{de}\,\omega_{f}{}^{de}\,D^{a}\omega^{c}{}_{gh}\,\omega_{b}{}^{g}{}_{i}\,\omega^{fhi}\,$ $+\tfrac{1}{128}D_{c}\tilde\Lambda_{de}\,\omega_{f}{}^{de}\,D^{a}\omega^{f}{}_{gh}\,\omega_{b}{}^{h}{}_{i}\,\omega^{cgi}\,$ $+\tfrac{1}{96}D_{c}\tilde\Lambda_{de}\,\omega_{f}{}^{de}\,\check\omega_{b}{}^{f}{}_{g}\,D^{a}\omega^{c}{}_{hi}\,\omega^{ghi}\,$ $+\tfrac{1}{192}D_{c}\tilde\Lambda_{de}\,\omega_{f}{}^{de}\,\omega_{b}{}^{f}{}_{g}\,D^{a}\omega^{c}{}_{hi}\,\omega^{ghi}\,$ $+\tfrac{1}{96}D_{c}\tilde\Lambda_{de}\,\omega_{f}{}^{de}\,\check\omega^{f}{}_{gb}\,D^{a}\omega^{c}{}_{hi}\,\omega^{ghi}\,$ $+\tfrac{1}{192}D_{c}\tilde\Lambda_{de}\,\omega_{f}{}^{de}\,\omega^{f}{}_{gb}\,D^{a}\omega^{c}{}_{hi}\,\omega^{ghi}\,$ $+\tfrac{1}{96}D_{c}\tilde\Lambda_{de}\,\omega_{f}{}^{de}\,\check\omega_{gb}{}^{f}\,D^{a}\omega^{c}{}_{hi}\,\omega^{ghi}\,$ $+\tfrac{1}{192}D_{c}\tilde\Lambda_{de}\,\omega_{f}{}^{de}\,\omega_{gb}{}^{f}\,D^{a}\omega^{c}{}_{hi}\,\omega^{ghi}\,$ $+\tfrac{3}{128}D_{c}\tilde\Lambda_{de}\,\omega_{b}{}^{d}{}_{f}\,\omega_{g}{}^{ef}\,D^{a}\omega^{c}{}_{hi}\,\omega^{ghi}\,$ $+\tfrac{1}{128}D_{c}\tilde\Lambda_{de}\,\omega_{b}{}^{d}{}_{f}\,\omega_{g}{}^{ef}\,D^{a}\omega^{g}{}_{hi}\,\omega^{chi}\,$ $+\tfrac{1}{16}D_{c}\tilde\Lambda_{de}\,\check\omega_{fgb}\,D^{a}\check\omega^{f}{}_{h}{}^{c}\,\omega^{gd}{}_{i}\,\omega^{hei}\,$ $-\tfrac{1}{32}D_{c}\tilde\Lambda_{de}\,\omega_{fgh}\,\check\omega^{d}{}_{b}{}^{f}\,D^{a}\omega_{i}{}^{hg}\,\check\omega^{eci}\,$ $-\tfrac{1}{16}D_{c}\tilde\Lambda_{de}\,\omega_{fg}{}^{d}\,\check\omega_{hb}{}^{f}\,D^{a}\omega_{i}{}^{eg}\,\check\omega^{hci}\,$ $+\tfrac{1}{128}D_{c}\tilde\Lambda_{de}\,D^{a}\omega_{f}{}^{e}{}_{g}\,\omega_{b}{}^{dg}\,\omega^{c}{}_{hi}\,\omega^{fhi}\,$ $+\tfrac{1}{32}D_{c}\tilde\Lambda_{de}\,D^{a}\omega_{fgh}\,\omega^{fhd}\,\omega_{b}{}^{e}{}_{i}\,\omega^{cgi}\,$ $+\tfrac{1}{128}\omega_{ecd}\,\omega_{bfg}\,\omega_{hi}{}^{g}\,D^{a}D^{h}\tilde\Lambda^{dc}\,\omega^{eif}\,$ $+\tfrac{1}{16}\omega_{ecd}\,\omega_{bfg}\,\omega_{hi}{}^{g}\,D^{a}D^{h}\tilde\Lambda^{ic}\,\omega^{edf}\,$ $-\tfrac{1}{16}\omega_{ecd}\,\omega_{bfg}\,\omega_{hi}{}^{g}\,\check\omega^{dhe}\,D^{a}D^{c}\tilde\Lambda^{if}\,$ $-\tfrac{1}{8}\omega_{ecd}\,\omega_{bfg}\,\omega_{h}{}^{cg}\,D^{a}D^{e}\tilde\Lambda^{d}{}_{i}\,\omega^{hif}\,$ $+\tfrac{1}{32}\omega_{ecd}\,\omega_{bfg}\,\omega_{h}{}^{cg}\,\omega^{ed}{}_{i}\,D^{a}D^{h}\tilde\Lambda^{if}\,$ $+\tfrac{1}{24}\omega_{ecd}\,\omega_{bfg}\,\omega_{h}{}^{cg}\,\check\omega_{i}{}^{eh}\,D^{a}D^{i}\tilde\Lambda^{df}\,$ $+\tfrac{1}{48}\omega_{ecd}\,\omega_{bfg}\,\omega_{h}{}^{cg}\,\omega_{i}{}^{eh}\,D^{a}D^{i}\tilde\Lambda^{df}\,$ $+\tfrac{1}{24}\omega_{ecd}\,\omega_{bfg}\,\omega_{h}{}^{cg}\,\check\omega^{eh}{}_{i}\,D^{a}D^{i}\tilde\Lambda^{df}\,$ $+\tfrac{1}{48}\omega_{ecd}\,\omega_{bfg}\,\omega_{h}{}^{cg}\,\omega^{eh}{}_{i}\,D^{a}D^{i}\tilde\Lambda^{df}\,$ $+\tfrac{1}{24}\omega_{ecd}\,\omega_{bfg}\,\omega_{h}{}^{cg}\,\check\omega^{h}{}_{i}{}^{e}\,D^{a}D^{i}\tilde\Lambda^{df}\,$ $+\tfrac{1}{48}\omega_{ecd}\,\omega_{bfg}\,\omega_{h}{}^{cg}\,\omega^{h}{}_{i}{}^{e}\,D^{a}D^{i}\tilde\Lambda^{df}\,$ $-\tfrac{1}{64}\omega_{ecd}\,D^{a}\omega^{e}{}_{fg}\,D_{h}\tilde\Lambda^{gf}\,\omega_{i}{}^{dc}\,\check\omega^{h}{}_{b}{}^{i}\,$ $-\tfrac{1}{64}\omega_{ecd}\,D^{a}\omega^{e}{}_{fg}\,D_{h}\tilde\Lambda^{dc}\,\omega_{i}{}^{gf}\,\check\omega^{h}{}_{b}{}^{i}\,$ $+\tfrac{1}{8}\omega_{ecd}\,\check\omega_{fbg}\,D^{a}D^{f}\tilde\Lambda_{h}{}^{c}\,\omega^{gd}{}_{i}\,\omega^{ehi}\,$ $-\tfrac{1}{8}\omega_{ecd}\,\check\omega_{fbg}\,D^{a}D^{f}\tilde\Lambda^{d}{}_{h}\,\omega^{gh}{}_{i}\,\omega^{eci}\,$ $+\tfrac{1}{24}\omega_{ecd}\,\check\omega_{b}{}^{e}{}_{f}\,D^{a}D^{d}\tilde\Lambda_{gh}\,\omega_{i}{}^{hg}\,\check\omega^{cfi}\,$ $+\tfrac{1}{48}\omega_{ecd}\,\omega_{b}{}^{e}{}_{f}\,D^{a}D^{d}\tilde\Lambda_{gh}\,\omega_{i}{}^{hg}\,\check\omega^{cfi}\,$ $+\tfrac{1}{24}\omega_{ecd}\,\check\omega^{e}{}_{fb}\,D^{a}D^{d}\tilde\Lambda_{gh}\,\omega_{i}{}^{hg}\,\check\omega^{cfi}\,$ $+\tfrac{1}{48}\omega_{ecd}\,\omega^{e}{}_{fb}\,D^{a}D^{d}\tilde\Lambda_{gh}\,\omega_{i}{}^{hg}\,\check\omega^{cfi}\,$ $+\tfrac{1}{24}\omega_{ecd}\,\check\omega_{fb}{}^{e}\,D^{a}D^{d}\tilde\Lambda_{gh}\,\omega_{i}{}^{hg}\,\check\omega^{cfi}\,$ $+\tfrac{1}{48}\omega_{ecd}\,\omega_{fb}{}^{e}\,D^{a}D^{d}\tilde\Lambda_{gh}\,\omega_{i}{}^{hg}\,\check\omega^{cfi}\,$ $-\tfrac{1}{96}\omega_{ecd}\,\check\omega_{b}{}^{e}{}_{f}\,D^{a}D_{g}\tilde\Lambda^{dc}\,\omega^{f}{}_{hi}\,\omega^{ghi}\,$ $-\tfrac{1}{192}\omega_{ecd}\,\omega_{b}{}^{e}{}_{f}\,D^{a}D_{g}\tilde\Lambda^{dc}\,\omega^{f}{}_{hi}\,\omega^{ghi}\,$ $-\tfrac{1}{96}\omega_{ecd}\,\check\omega^{e}{}_{fb}\,D^{a}D_{g}\tilde\Lambda^{dc}\,\omega^{f}{}_{hi}\,\omega^{ghi}\,$ $-\tfrac{1}{192}\omega_{ecd}\,\omega^{e}{}_{fb}\,D^{a}D_{g}\tilde\Lambda^{dc}\,\omega^{f}{}_{hi}\,\omega^{ghi}\,$ $-\tfrac{1}{96}\omega_{ecd}\,\check\omega_{fb}{}^{e}\,D^{a}D_{g}\tilde\Lambda^{dc}\,\omega^{f}{}_{hi}\,\omega^{ghi}\,$ $-\tfrac{1}{192}\omega_{ecd}\,\omega_{fb}{}^{e}\,D^{a}D_{g}\tilde\Lambda^{dc}\,\omega^{f}{}_{hi}\,\omega^{ghi}\,$ $+\tfrac{1}{32}\omega_{ecd}\,\omega^{ed}{}_{f}\,D^{a}D^{c}\tilde\Lambda_{gh}\,\omega_{i}{}^{hg}\,\check\omega^{f}{}_{b}{}^{i}\,$ $-\tfrac{1}{12}\omega_{ecd}\,\check\omega_{bfg}\,D^{a}D^{e}\tilde\Lambda^{d}{}_{h}\,\omega^{fh}{}_{i}\,\omega^{gci}\,$ $-\tfrac{1}{24}\omega_{ecd}\,\omega_{bfg}\,D^{a}D^{e}\tilde\Lambda^{d}{}_{h}\,\omega^{fh}{}_{i}\,\omega^{gci}\,$ $-\tfrac{1}{12}\omega_{ecd}\,\check\omega_{fgb}\,D^{a}D^{e}\tilde\Lambda^{d}{}_{h}\,\omega^{fh}{}_{i}\,\omega^{gci}\,$ $-\tfrac{1}{24}\omega_{ecd}\,\omega_{fgb}\,D^{a}D^{e}\tilde\Lambda^{d}{}_{h}\,\omega^{fh}{}_{i}\,\omega^{gci}\,$ $-\tfrac{1}{12}\omega_{ecd}\,\check\omega_{gbf}\,D^{a}D^{e}\tilde\Lambda^{d}{}_{h}\,\omega^{fh}{}_{i}\,\omega^{gci}\,$ $-\tfrac{1}{24}\omega_{ecd}\,\omega_{gbf}\,D^{a}D^{e}\tilde\Lambda^{d}{}_{h}\,\omega^{fh}{}_{i}\,\omega^{gci}\,$ $-\tfrac{3}{32}D^{a}D_{c}\tilde\Lambda_{de}\,\omega_{b}{}^{e}{}_{f}\,\omega_{gh}{}^{f}\,\omega^{gh}{}_{i}\,\omega^{cdi}\,$ $+\tfrac{1}{16}D^{a}D_{c}\tilde\Lambda_{de}\,\omega_{b}{}^{e}{}_{f}\,\omega_{gh}{}^{f}\,\omega^{ch}{}_{i}\,\omega^{gdi}\,$ $-\tfrac{1}{32}D^{a}D_{c}\tilde\Lambda_{de}\,\omega_{fgh}\,\check\omega^{d}{}_{b}{}^{f}\,\omega_{i}{}^{hg}\,\check\omega^{eci}\,$ $+\tfrac{1}{16}D^{a}D_{c}\tilde\Lambda_{de}\,\check\omega_{fgb}\,\check\omega^{f}{}_{h}{}^{c}\,\omega^{gd}{}_{i}\,\omega^{hei}\,$ $+\tfrac{3}{128}D^{a}D_{c}\tilde\Lambda_{de}\,\omega_{b}{}^{d}{}_{f}\,\omega_{g}{}^{ef}\,\omega^{c}{}_{hi}\,\omega^{ghi}\,$ $-\tfrac{1}{32}D^{a}D_{c}\tilde\Lambda_{de}\,\omega_{f}{}^{ed}\,\check\omega_{gh}{}^{f}\,\omega_{b}{}^{c}{}_{i}\,\omega^{hgi}\,$ $+\tfrac{1}{16}D^{a}D_{c}\tilde\Lambda_{de}\,\omega_{f}{}^{ed}\,\check\omega_{gh}{}^{f}\,\omega_{b}{}^{g}{}_{i}\,\omega^{hci}\,$ $+\tfrac{1}{6}D^{a}D_{c}\tilde\Lambda_{de}\,\omega_{f}{}^{e}{}_{g}\,\omega_{h}{}^{dg}\,\check\omega^{c}{}_{bi}\,\check\omega^{fhi}\,$ $+\tfrac{1}{12}D^{a}D_{c}\tilde\Lambda_{de}\,\omega_{f}{}^{e}{}_{g}\,\omega_{h}{}^{dg}\,\check\omega^{c}{}_{bi}\,\omega^{fhi}\,$ $+\tfrac{1}{12}D^{a}D_{c}\tilde\Lambda_{de}\,\omega_{f}{}^{e}{}_{g}\,\omega_{h}{}^{dg}\,\check\omega^{c}{}_{bi}\,\check\omega^{ifh}\,$ $+\tfrac{1}{24}D^{a}D_{c}\tilde\Lambda_{de}\,\omega_{f}{}^{e}{}_{g}\,\omega_{h}{}^{dg}\,\check\omega^{c}{}_{bi}\,\omega^{ifh}\,$
\end{flushleft}

\paragraph*{Terms with 5 connections and 1 derivative (102 terms).}\nopagebreak
\begin{flushleft}\scriptsize
$-\tfrac{1}{12}D^{a}\tilde\Lambda_{cd}\,\omega_{e}{}^{d}{}_{f}\,\omega_{gh}{}^{f}\,\check\omega_{b}{}^{e}{}_{i}\,\omega^{ih}{}_{j}\,\omega^{gcj}\,$ $-\tfrac{1}{24}D^{a}\tilde\Lambda_{cd}\,\omega_{e}{}^{d}{}_{f}\,\omega_{gh}{}^{f}\,\omega_{b}{}^{e}{}_{i}\,\omega^{ih}{}_{j}\,\omega^{gcj}\,$ $-\tfrac{1}{12}D^{a}\tilde\Lambda_{cd}\,\omega_{e}{}^{d}{}_{f}\,\omega_{gh}{}^{f}\,\check\omega^{e}{}_{ib}\,\omega^{ih}{}_{j}\,\omega^{gcj}\,$ $-\tfrac{1}{24}D^{a}\tilde\Lambda_{cd}\,\omega_{e}{}^{d}{}_{f}\,\omega_{gh}{}^{f}\,\omega^{e}{}_{ib}\,\omega^{ih}{}_{j}\,\omega^{gcj}\,$ $-\tfrac{1}{12}D^{a}\tilde\Lambda_{cd}\,\omega_{e}{}^{d}{}_{f}\,\omega_{gh}{}^{f}\,\check\omega_{ib}{}^{e}\,\omega^{ih}{}_{j}\,\omega^{gcj}\,$ $-\tfrac{1}{24}D^{a}\tilde\Lambda_{cd}\,\omega_{e}{}^{d}{}_{f}\,\omega_{gh}{}^{f}\,\omega_{ib}{}^{e}\,\omega^{ih}{}_{j}\,\omega^{gcj}\,$ $+\tfrac{1}{24}D^{a}\tilde\Lambda_{cd}\,\omega_{e}{}^{d}{}_{f}\,\omega_{gh}{}^{f}\,\check\omega_{b}{}^{e}{}_{i}\,\omega^{gh}{}_{j}\,\omega^{icj}\,$ $+\tfrac{1}{48}D^{a}\tilde\Lambda_{cd}\,\omega_{e}{}^{d}{}_{f}\,\omega_{gh}{}^{f}\,\omega_{b}{}^{e}{}_{i}\,\omega^{gh}{}_{j}\,\omega^{icj}\,$ $+\tfrac{1}{12}D^{a}\tilde\Lambda_{cd}\,\omega_{e}{}^{d}{}_{f}\,\omega_{gh}{}^{f}\,\check\omega^{e}{}_{ib}\,\omega^{gh}{}_{j}\,\omega^{icj}\,$ $+\tfrac{1}{24}D^{a}\tilde\Lambda_{cd}\,\omega_{e}{}^{d}{}_{f}\,\omega_{gh}{}^{f}\,\omega^{e}{}_{ib}\,\omega^{gh}{}_{j}\,\omega^{icj}\,$ $-\tfrac{1}{18}D^{a}\tilde\Lambda_{cd}\,\omega_{e}{}^{d}{}_{f}\,\omega_{gh}{}^{f}\,\check\omega_{b}{}^{e}{}_{i}\,\check\omega^{i}{}_{j}{}^{g}\,\omega^{jhc}\,$ $-\tfrac{1}{36}D^{a}\tilde\Lambda_{cd}\,\omega_{e}{}^{d}{}_{f}\,\omega_{gh}{}^{f}\,\check\omega_{b}{}^{e}{}_{i}\,\omega^{i}{}_{j}{}^{g}\,\omega^{jhc}\,$ $-\tfrac{1}{18}D^{a}\tilde\Lambda_{cd}\,\omega_{e}{}^{d}{}_{f}\,\omega_{gh}{}^{f}\,\check\omega_{b}{}^{e}{}_{i}\,\check\omega_{j}{}^{gi}\,\omega^{jhc}\,$ $-\tfrac{1}{36}D^{a}\tilde\Lambda_{cd}\,\omega_{e}{}^{d}{}_{f}\,\omega_{gh}{}^{f}\,\check\omega_{b}{}^{e}{}_{i}\,\omega_{j}{}^{gi}\,\omega^{jhc}\,$ $-\tfrac{1}{18}D^{a}\tilde\Lambda_{cd}\,\omega_{e}{}^{d}{}_{f}\,\omega_{gh}{}^{f}\,\check\omega_{b}{}^{e}{}_{i}\,\check\omega^{gi}{}_{j}\,\omega^{jhc}\,$ $-\tfrac{1}{36}D^{a}\tilde\Lambda_{cd}\,\omega_{e}{}^{d}{}_{f}\,\omega_{gh}{}^{f}\,\check\omega_{b}{}^{e}{}_{i}\,\omega^{gi}{}_{j}\,\omega^{jhc}\,$ $-\tfrac{1}{36}D^{a}\tilde\Lambda_{cd}\,\omega_{e}{}^{d}{}_{f}\,\omega_{gh}{}^{f}\,\omega_{b}{}^{e}{}_{i}\,\check\omega^{i}{}_{j}{}^{g}\,\omega^{jhc}\,$ $-\tfrac{1}{72}D^{a}\tilde\Lambda_{cd}\,\omega_{e}{}^{d}{}_{f}\,\omega_{gh}{}^{f}\,\omega_{b}{}^{e}{}_{i}\,\omega^{i}{}_{j}{}^{g}\,\omega^{jhc}\,$ $-\tfrac{1}{36}D^{a}\tilde\Lambda_{cd}\,\omega_{e}{}^{d}{}_{f}\,\omega_{gh}{}^{f}\,\omega_{b}{}^{e}{}_{i}\,\check\omega_{j}{}^{gi}\,\omega^{jhc}\,$ $-\tfrac{1}{72}D^{a}\tilde\Lambda_{cd}\,\omega_{e}{}^{d}{}_{f}\,\omega_{gh}{}^{f}\,\omega_{b}{}^{e}{}_{i}\,\omega_{j}{}^{gi}\,\omega^{jhc}\,$ $-\tfrac{1}{36}D^{a}\tilde\Lambda_{cd}\,\omega_{e}{}^{d}{}_{f}\,\omega_{gh}{}^{f}\,\omega_{b}{}^{e}{}_{i}\,\check\omega^{gi}{}_{j}\,\omega^{jhc}\,$ $-\tfrac{1}{72}D^{a}\tilde\Lambda_{cd}\,\omega_{e}{}^{d}{}_{f}\,\omega_{gh}{}^{f}\,\omega_{b}{}^{e}{}_{i}\,\omega^{gi}{}_{j}\,\omega^{jhc}\,$ $-\tfrac{1}{18}D^{a}\tilde\Lambda_{cd}\,\omega_{e}{}^{d}{}_{f}\,\omega_{gh}{}^{f}\,\check\omega^{e}{}_{ib}\,\check\omega^{i}{}_{j}{}^{g}\,\omega^{jhc}\,$ $-\tfrac{1}{36}D^{a}\tilde\Lambda_{cd}\,\omega_{e}{}^{d}{}_{f}\,\omega_{gh}{}^{f}\,\check\omega^{e}{}_{ib}\,\omega^{i}{}_{j}{}^{g}\,\omega^{jhc}\,$ $-\tfrac{1}{18}D^{a}\tilde\Lambda_{cd}\,\omega_{e}{}^{d}{}_{f}\,\omega_{gh}{}^{f}\,\check\omega^{e}{}_{ib}\,\check\omega_{j}{}^{gi}\,\omega^{jhc}\,$ $-\tfrac{1}{36}D^{a}\tilde\Lambda_{cd}\,\omega_{e}{}^{d}{}_{f}\,\omega_{gh}{}^{f}\,\check\omega^{e}{}_{ib}\,\omega_{j}{}^{gi}\,\omega^{jhc}\,$ $-\tfrac{1}{18}D^{a}\tilde\Lambda_{cd}\,\omega_{e}{}^{d}{}_{f}\,\omega_{gh}{}^{f}\,\check\omega^{e}{}_{ib}\,\check\omega^{gi}{}_{j}\,\omega^{jhc}\,$ $-\tfrac{1}{36}D^{a}\tilde\Lambda_{cd}\,\omega_{e}{}^{d}{}_{f}\,\omega_{gh}{}^{f}\,\check\omega^{e}{}_{ib}\,\omega^{gi}{}_{j}\,\omega^{jhc}\,$ $-\tfrac{1}{36}D^{a}\tilde\Lambda_{cd}\,\omega_{e}{}^{d}{}_{f}\,\omega_{gh}{}^{f}\,\omega^{e}{}_{ib}\,\check\omega^{i}{}_{j}{}^{g}\,\omega^{jhc}\,$ $-\tfrac{1}{72}D^{a}\tilde\Lambda_{cd}\,\omega_{e}{}^{d}{}_{f}\,\omega_{gh}{}^{f}\,\omega^{e}{}_{ib}\,\omega^{i}{}_{j}{}^{g}\,\omega^{jhc}\,$ $-\tfrac{1}{36}D^{a}\tilde\Lambda_{cd}\,\omega_{e}{}^{d}{}_{f}\,\omega_{gh}{}^{f}\,\omega^{e}{}_{ib}\,\check\omega_{j}{}^{gi}\,\omega^{jhc}\,$ $-\tfrac{1}{72}D^{a}\tilde\Lambda_{cd}\,\omega_{e}{}^{d}{}_{f}\,\omega_{gh}{}^{f}\,\omega^{e}{}_{ib}\,\omega_{j}{}^{gi}\,\omega^{jhc}\,$ $-\tfrac{1}{36}D^{a}\tilde\Lambda_{cd}\,\omega_{e}{}^{d}{}_{f}\,\omega_{gh}{}^{f}\,\omega^{e}{}_{ib}\,\check\omega^{gi}{}_{j}\,\omega^{jhc}\,$ $-\tfrac{1}{72}D^{a}\tilde\Lambda_{cd}\,\omega_{e}{}^{d}{}_{f}\,\omega_{gh}{}^{f}\,\omega^{e}{}_{ib}\,\omega^{gi}{}_{j}\,\omega^{jhc}\,$ $-\tfrac{1}{18}D^{a}\tilde\Lambda_{cd}\,\omega_{e}{}^{d}{}_{f}\,\omega_{gh}{}^{f}\,\check\omega_{ib}{}^{e}\,\check\omega^{i}{}_{j}{}^{g}\,\omega^{jhc}\,$ $-\tfrac{1}{36}D^{a}\tilde\Lambda_{cd}\,\omega_{e}{}^{d}{}_{f}\,\omega_{gh}{}^{f}\,\check\omega_{ib}{}^{e}\,\omega^{i}{}_{j}{}^{g}\,\omega^{jhc}\,$ $-\tfrac{1}{18}D^{a}\tilde\Lambda_{cd}\,\omega_{e}{}^{d}{}_{f}\,\omega_{gh}{}^{f}\,\check\omega_{ib}{}^{e}\,\check\omega_{j}{}^{gi}\,\omega^{jhc}\,$ $-\tfrac{1}{36}D^{a}\tilde\Lambda_{cd}\,\omega_{e}{}^{d}{}_{f}\,\omega_{gh}{}^{f}\,\check\omega_{ib}{}^{e}\,\omega_{j}{}^{gi}\,\omega^{jhc}\,$ $-\tfrac{1}{18}D^{a}\tilde\Lambda_{cd}\,\omega_{e}{}^{d}{}_{f}\,\omega_{gh}{}^{f}\,\check\omega_{ib}{}^{e}\,\check\omega^{gi}{}_{j}\,\omega^{jhc}\,$ $-\tfrac{1}{36}D^{a}\tilde\Lambda_{cd}\,\omega_{e}{}^{d}{}_{f}\,\omega_{gh}{}^{f}\,\check\omega_{ib}{}^{e}\,\omega^{gi}{}_{j}\,\omega^{jhc}\,$ $-\tfrac{1}{36}D^{a}\tilde\Lambda_{cd}\,\omega_{e}{}^{d}{}_{f}\,\omega_{gh}{}^{f}\,\omega_{ib}{}^{e}\,\check\omega^{i}{}_{j}{}^{g}\,\omega^{jhc}\,$ $-\tfrac{1}{72}D^{a}\tilde\Lambda_{cd}\,\omega_{e}{}^{d}{}_{f}\,\omega_{gh}{}^{f}\,\omega_{ib}{}^{e}\,\omega^{i}{}_{j}{}^{g}\,\omega^{jhc}\,$ $-\tfrac{1}{36}D^{a}\tilde\Lambda_{cd}\,\omega_{e}{}^{d}{}_{f}\,\omega_{gh}{}^{f}\,\omega_{ib}{}^{e}\,\check\omega_{j}{}^{gi}\,\omega^{jhc}\,$ $-\tfrac{1}{72}D^{a}\tilde\Lambda_{cd}\,\omega_{e}{}^{d}{}_{f}\,\omega_{gh}{}^{f}\,\omega_{ib}{}^{e}\,\omega_{j}{}^{gi}\,\omega^{jhc}\,$ $-\tfrac{1}{36}D^{a}\tilde\Lambda_{cd}\,\omega_{e}{}^{d}{}_{f}\,\omega_{gh}{}^{f}\,\omega_{ib}{}^{e}\,\check\omega^{gi}{}_{j}\,\omega^{jhc}\,$ $-\tfrac{1}{72}D^{a}\tilde\Lambda_{cd}\,\omega_{e}{}^{d}{}_{f}\,\omega_{gh}{}^{f}\,\omega_{ib}{}^{e}\,\omega^{gi}{}_{j}\,\omega^{jhc}\,$ $-\tfrac{1}{8}D^{a}\tilde\Lambda_{cd}\,\omega_{e}{}^{d}{}_{f}\,\omega_{gh}{}^{f}\,\omega^{eh}{}_{i}\,\omega_{b}{}^{i}{}_{j}\,\omega^{gcj}\,$ $+\tfrac{1}{8}D^{a}\tilde\Lambda_{cd}\,\omega_{e}{}^{d}{}_{f}\,\omega_{gh}{}^{f}\,\omega^{gh}{}_{i}\,\omega_{b}{}^{i}{}_{j}\,\omega^{ecj}\,$ $-\tfrac{1}{16}D^{a}\tilde\Lambda_{cd}\,\omega_{e}{}^{d}{}_{f}\,\omega_{gh}{}^{f}\,\omega^{e}{}_{i}{}^{c}\,\omega_{b}{}^{h}{}_{j}\,\omega^{gij}\,$ $-\tfrac{1}{12}D^{a}\tilde\Lambda_{cd}\,\omega_{e}{}^{d}{}_{f}\,\omega_{gh}{}^{f}\,\check\omega_{b}{}^{eg}\,\omega_{i}{}^{h}{}_{j}\,\omega^{ijc}\,$ $-\tfrac{1}{24}D^{a}\tilde\Lambda_{cd}\,\omega_{e}{}^{d}{}_{f}\,\omega_{gh}{}^{f}\,\omega_{b}{}^{eg}\,\omega_{i}{}^{h}{}_{j}\,\omega^{ijc}\,$ $-\tfrac{1}{12}D^{a}\tilde\Lambda_{cd}\,\omega_{e}{}^{d}{}_{f}\,\omega_{gh}{}^{f}\,\check\omega^{eg}{}_{b}\,\omega_{i}{}^{h}{}_{j}\,\omega^{ijc}\,$ $-\tfrac{1}{24}D^{a}\tilde\Lambda_{cd}\,\omega_{e}{}^{d}{}_{f}\,\omega_{gh}{}^{f}\,\omega^{eg}{}_{b}\,\omega_{i}{}^{h}{}_{j}\,\omega^{ijc}\,$ $-\tfrac{1}{12}D^{a}\tilde\Lambda_{cd}\,\omega_{e}{}^{d}{}_{f}\,\omega_{gh}{}^{f}\,\check\omega^{g}{}_{b}{}^{e}\,\omega_{i}{}^{h}{}_{j}\,\omega^{ijc}\,$ $-\tfrac{1}{24}D^{a}\tilde\Lambda_{cd}\,\omega_{e}{}^{d}{}_{f}\,\omega_{gh}{}^{f}\,\omega^{g}{}_{b}{}^{e}\,\omega_{i}{}^{h}{}_{j}\,\omega^{ijc}\,$ $+\tfrac{1}{24}D^{a}\tilde\Lambda_{cd}\,\omega_{e}{}^{d}{}_{f}\,\omega_{gh}{}^{f}\,\check\omega_{bi}{}^{g}\,\omega^{ih}{}_{j}\,\omega^{ecj}\,$ $+\tfrac{1}{48}D^{a}\tilde\Lambda_{cd}\,\omega_{e}{}^{d}{}_{f}\,\omega_{gh}{}^{f}\,\omega_{bi}{}^{g}\,\omega^{ih}{}_{j}\,\omega^{ecj}\,$ $+\tfrac{1}{12}D^{a}\tilde\Lambda_{cd}\,\omega_{e}{}^{d}{}_{f}\,\omega_{gh}{}^{f}\,\check\omega_{i}{}^{g}{}_{b}\,\omega^{ih}{}_{j}\,\omega^{ecj}\,$ $+\tfrac{1}{24}D^{a}\tilde\Lambda_{cd}\,\omega_{e}{}^{d}{}_{f}\,\omega_{gh}{}^{f}\,\omega_{i}{}^{g}{}_{b}\,\omega^{ih}{}_{j}\,\omega^{ecj}\,$ $-\tfrac{1}{12}D^{a}\tilde\Lambda_{cd}\,\omega_{e}{}^{d}{}_{f}\,\omega_{gh}{}^{f}\,\check\omega^{eg}{}_{i}\,\omega_{b}{}^{h}{}_{j}\,\omega^{icj}\,$ $-\tfrac{1}{24}D^{a}\tilde\Lambda_{cd}\,\omega_{e}{}^{d}{}_{f}\,\omega_{gh}{}^{f}\,\omega^{eg}{}_{i}\,\omega_{b}{}^{h}{}_{j}\,\omega^{icj}\,$ $-\tfrac{1}{12}D^{a}\tilde\Lambda_{cd}\,\omega_{e}{}^{d}{}_{f}\,\omega_{gh}{}^{f}\,\check\omega^{g}{}_{i}{}^{e}\,\omega_{b}{}^{h}{}_{j}\,\omega^{icj}\,$ $-\tfrac{1}{24}D^{a}\tilde\Lambda_{cd}\,\omega_{e}{}^{d}{}_{f}\,\omega_{gh}{}^{f}\,\omega^{g}{}_{i}{}^{e}\,\omega_{b}{}^{h}{}_{j}\,\omega^{icj}\,$ $-\tfrac{1}{12}D^{a}\tilde\Lambda_{cd}\,\omega_{e}{}^{d}{}_{f}\,\omega_{gh}{}^{f}\,\check\omega_{i}{}^{eg}\,\omega_{b}{}^{h}{}_{j}\,\omega^{icj}\,$ $-\tfrac{1}{24}D^{a}\tilde\Lambda_{cd}\,\omega_{e}{}^{d}{}_{f}\,\omega_{gh}{}^{f}\,\omega_{i}{}^{eg}\,\omega_{b}{}^{h}{}_{j}\,\omega^{icj}\,$ $-\tfrac{1}{8}D^{a}\tilde\Lambda_{cd}\,\omega_{b}{}^{d}{}_{e}\,\omega_{fg}{}^{e}\,\omega_{i}{}^{c}{}_{h}\,\omega^{ig}{}_{j}\,\omega^{fhj}\,$ $+\tfrac{3}{32}D^{a}\tilde\Lambda_{cd}\,\omega_{b}{}^{d}{}_{e}\,\omega_{fg}{}^{e}\,\omega_{i}{}^{c}{}_{h}\,\omega^{fg}{}_{j}\,\omega^{ihj}\,$ $+\tfrac{1}{16}D^{a}\tilde\Lambda_{cd}\,\omega_{b}{}^{d}{}_{e}\,\omega_{fg}{}^{e}\,\check\omega_{h}{}^{f}{}_{i}\,\omega_{j}{}^{gc}\,\check\omega^{hij}\,$ $-\tfrac{1}{16}D^{a}\tilde\Lambda_{cd}\,\omega_{b}{}^{d}{}_{e}\,\omega_{fg}{}^{e}\,\omega_{h}{}^{g}{}_{i}\,\omega^{hi}{}_{j}\,\omega^{fcj}\,$ $+\tfrac{1}{12}D^{a}\tilde\Lambda_{cd}\,\omega_{b}{}^{d}{}_{e}\,\omega_{fg}{}^{e}\,\check\omega_{hi}{}^{f}\,\omega^{hg}{}_{j}\,\omega^{icj}\,$ $+\tfrac{1}{24}D^{a}\tilde\Lambda_{cd}\,\omega_{b}{}^{d}{}_{e}\,\omega_{fg}{}^{e}\,\omega_{hi}{}^{f}\,\omega^{hg}{}_{j}\,\omega^{icj}\,$ $+\tfrac{1}{12}D^{a}\tilde\Lambda_{cd}\,\omega_{b}{}^{d}{}_{e}\,\omega_{fg}{}^{e}\,\check\omega_{i}{}^{f}{}_{h}\,\omega^{hg}{}_{j}\,\omega^{icj}\,$ $+\tfrac{1}{24}D^{a}\tilde\Lambda_{cd}\,\omega_{b}{}^{d}{}_{e}\,\omega_{fg}{}^{e}\,\omega_{i}{}^{f}{}_{h}\,\omega^{hg}{}_{j}\,\omega^{icj}\,$ $+\tfrac{1}{12}D^{a}\tilde\Lambda_{cd}\,\omega_{b}{}^{d}{}_{e}\,\omega_{fg}{}^{e}\,\check\omega^{f}{}_{hi}\,\omega^{hg}{}_{j}\,\omega^{icj}\,$ $+\tfrac{1}{24}D^{a}\tilde\Lambda_{cd}\,\omega_{b}{}^{d}{}_{e}\,\omega_{fg}{}^{e}\,\omega^{f}{}_{hi}\,\omega^{hg}{}_{j}\,\omega^{icj}\,$ $+\tfrac{1}{32}D^{a}\tilde\Lambda_{cd}\,\omega_{f}{}^{d}{}_{e}\,\omega_{ghi}\,\check\omega^{c}{}_{b}{}^{g}\,\omega_{j}{}^{ih}\,\check\omega^{efj}\,$ $-\tfrac{3}{128}D^{a}\tilde\Lambda_{cd}\,\omega_{f}{}^{d}{}_{e}\,\omega_{b}{}^{c}{}_{g}\,\omega_{h}{}^{eg}\,\omega^{f}{}_{ij}\,\omega^{hij}\,$ $+\tfrac{3}{128}D^{a}\tilde\Lambda_{cd}\,\omega_{f}{}^{d}{}_{e}\,\omega_{b}{}^{e}{}_{g}\,\omega_{h}{}^{cg}\,\omega^{h}{}_{ij}\,\omega^{fij}\,$ $+\tfrac{1}{32}D^{a}\tilde\Lambda_{cd}\,\omega_{f}{}^{d}{}_{e}\,\omega_{gh}{}^{c}\,\omega^{fe}{}_{i}\,\omega_{b}{}^{i}{}_{j}\,\omega^{ghj}\,$ $+\tfrac{1}{8}D^{a}\tilde\Lambda_{cd}\,\omega_{f}{}^{d}{}_{e}\,\omega_{bgh}\,\omega_{i}{}^{ch}\,\omega^{fe}{}_{j}\,\omega^{igj}\,$ $-\tfrac{1}{16}D^{a}\tilde\Lambda_{cd}\,\omega_{e}{}^{c}{}_{f}\,\omega_{g}{}^{df}\,\check\omega_{h}{}^{g}{}_{i}\,\omega^{ih}{}_{j}\,\check\omega^{je}{}_{b}\,$ $+\tfrac{1}{16}D^{a}\tilde\Lambda_{cd}\,\omega_{e}{}^{c}{}_{f}\,\omega_{g}{}^{df}\,\check\omega_{h}{}^{g}{}_{i}\,\omega_{b}{}^{h}{}_{j}\,\check\omega^{jei}\,$ $+\tfrac{1}{24}D^{a}\tilde\Lambda_{cd}\,\omega_{e}{}^{c}{}_{f}\,\omega_{g}{}^{df}\,\check\omega_{h}{}^{g}{}_{i}\,\check\omega^{he}{}_{j}\,\check\omega_{b}{}^{ij}\,$ $+\tfrac{1}{48}D^{a}\tilde\Lambda_{cd}\,\omega_{e}{}^{c}{}_{f}\,\omega_{g}{}^{df}\,\check\omega_{h}{}^{g}{}_{i}\,\check\omega^{he}{}_{j}\,\omega_{b}{}^{ij}\,$ $+\tfrac{1}{12}D^{a}\tilde\Lambda_{cd}\,\omega_{e}{}^{c}{}_{f}\,\omega_{g}{}^{df}\,\check\omega_{h}{}^{g}{}_{i}\,\check\omega^{he}{}_{j}\,\check\omega^{ij}{}_{b}\,$ $+\tfrac{1}{24}D^{a}\tilde\Lambda_{cd}\,\omega_{e}{}^{c}{}_{f}\,\omega_{g}{}^{df}\,\check\omega_{h}{}^{g}{}_{i}\,\check\omega^{he}{}_{j}\,\omega^{ij}{}_{b}\,$ $-\tfrac{1}{48}D^{a}\tilde\Lambda_{cd}\,\omega_{e}{}^{c}{}_{f}\,\omega_{g}{}^{df}\,\check\omega_{b}{}^{e}{}_{h}\,\omega^{h}{}_{ij}\,\omega^{gij}\,$ $-\tfrac{1}{96}D^{a}\tilde\Lambda_{cd}\,\omega_{e}{}^{c}{}_{f}\,\omega_{g}{}^{df}\,\omega_{b}{}^{e}{}_{h}\,\omega^{h}{}_{ij}\,\omega^{gij}\,$ $-\tfrac{1}{48}D^{a}\tilde\Lambda_{cd}\,\omega_{e}{}^{c}{}_{f}\,\omega_{g}{}^{df}\,\check\omega^{e}{}_{hb}\,\omega^{h}{}_{ij}\,\omega^{gij}\,$ $-\tfrac{1}{96}D^{a}\tilde\Lambda_{cd}\,\omega_{e}{}^{c}{}_{f}\,\omega_{g}{}^{df}\,\omega^{e}{}_{hb}\,\omega^{h}{}_{ij}\,\omega^{gij}\,$ $-\tfrac{1}{48}D^{a}\tilde\Lambda_{cd}\,\omega_{e}{}^{c}{}_{f}\,\omega_{g}{}^{df}\,\check\omega_{hb}{}^{e}\,\omega^{h}{}_{ij}\,\omega^{gij}\,$ $-\tfrac{1}{96}D^{a}\tilde\Lambda_{cd}\,\omega_{e}{}^{c}{}_{f}\,\omega_{g}{}^{df}\,\omega_{hb}{}^{e}\,\omega^{h}{}_{ij}\,\omega^{gij}\,$ $-\tfrac{1}{16}D^{a}\tilde\Lambda_{cd}\,\omega_{efg}\,\check\omega^{d}{}_{h}{}^{e}\,\check\omega^{c}{}_{ib}\,\omega^{ig}{}_{j}\,\omega^{hfj}\,$ $+\tfrac{1}{32}D^{a}\tilde\Lambda_{cd}\,\omega_{efg}\,\check\omega^{d}{}_{h}{}^{e}\,\omega_{bi}{}^{c}\,\omega_{j}{}^{gf}\,\check\omega^{ihj}\,$ $+\tfrac{1}{48}D^{a}\tilde\Lambda_{cd}\,\omega_{efg}\,\check\omega^{d}{}_{h}{}^{e}\,\check\omega_{bi}{}^{h}\,\omega_{j}{}^{gf}\,\check\omega^{cij}\,$ $+\tfrac{1}{96}D^{a}\tilde\Lambda_{cd}\,\omega_{efg}\,\check\omega^{d}{}_{h}{}^{e}\,\omega_{bi}{}^{h}\,\omega_{j}{}^{gf}\,\check\omega^{cij}\,$ $+\tfrac{1}{24}D^{a}\tilde\Lambda_{cd}\,\omega_{efg}\,\check\omega^{d}{}_{h}{}^{e}\,\check\omega_{i}{}^{h}{}_{b}\,\omega_{j}{}^{gf}\,\check\omega^{cij}\,$ $+\tfrac{1}{48}D^{a}\tilde\Lambda_{cd}\,\omega_{efg}\,\check\omega^{d}{}_{h}{}^{e}\,\omega_{i}{}^{h}{}_{b}\,\omega_{j}{}^{gf}\,\check\omega^{cij}\,$ $+\tfrac{1}{64}D^{a}\tilde\Lambda_{cd}\,\omega_{bef}\,\omega_{gh}{}^{f}\,\omega_{i}{}^{he}\,\omega^{gd}{}_{j}\,\omega^{icj}\,$ $+\tfrac{1}{16}D^{a}\tilde\Lambda_{cd}\,\omega_{bef}\,\omega_{gh}{}^{f}\,\check\omega^{dg}{}_{i}\,\omega_{j}{}^{he}\,\check\omega^{cij}\,$ $+\tfrac{1}{16}D^{a}\tilde\Lambda_{cd}\,\omega_{efg}\,\omega_{h}{}^{gf}\,\check\omega_{ib}{}^{h}\,\omega_{j}{}^{di}\,\check\omega^{cej}\,$ $-\tfrac{1}{16}D^{a}\tilde\Lambda_{cd}\,\check\omega_{efg}\,\omega_{bhi}\,\omega^{fci}\,\omega_{j}{}^{dh}\,\check\omega^{egj}\,$
\end{flushleft}

}

\section{The redefinition of the two-form}
\label{app:twoform}

This appendix contains the rules for the components \eqref{Xblocks} in the frame $\mathring\cE$, the derivation of \eqref{HhatB} and \eqref{Bredef}, and the cubic term of the redefinition of the two-form. Flat indices are contracted with $g_{ab}$ and internal indices with $\kappa_{\alpha\beta}$, and $X^{\alpha}$, $Y^{\alpha}$ denote objects with an internal index, possibly with tensor indices, with the components $X_{ab}$, $X_{a\alpha}$ and $X'_{\alpha\beta}$ of \eqref{Xblocks}.

\paragraph*{Components in the frame $\mathring\cE$.} With the components \eqref{Xblocks}, the rule \eqref{dsrule} takes the following form. The contraction of two such objects is
\begin{equation}
\kappa_{\alpha\beta}\,X^{\alpha}Y^{\beta}=\frac b2\,\Big[X_{ab}\,Y^{ab}+X_{a\alpha}\,Y^{a\alpha}-g\,f_{\alpha\beta\gamma}\,X'^{\alpha\beta}\,Y^{\gamma}-g\,f_{\alpha\beta\gamma}\,X^{\gamma}\,Y'^{\alpha\beta}+X'_{\alpha\beta}\,Y'^{\alpha\beta}\Big]\,.
\label{covrule}
\end{equation}
The first two terms are the contractions over the Lorentz and the mixed components, and the remaining ones are the internal contraction without its purely adjoint part, $g^{2}f_{\alpha\beta\gamma}f^{\alpha\beta}{}_{\delta}X^{\gamma}Y^{\delta}$, which is proportional to $\kappa_{\alpha\beta}X^{\alpha}Y^{\beta}$ and has been moved to the left-hand side. The rule is exact. It is recursive, because the right-hand side contains contractions of the same kind, but each of them is of higher order in $b$, so that a finite number of steps gives any contraction to a given order. The components $X_{ab}$ have the opposite sign with respect to the ones used in \eqref{leadingrules}. The components of $Z^{\alpha}=g\,f^{\alpha}{}_{\beta\gamma}X^{\beta}Y^{\gamma}$ are
\begin{align}
Z_{ab}&=X_{ac}Y^{c}{}_{b}-Y_{ac}X^{c}{}_{b}-\tfrac12\,X_{a\alpha}\,Y_{b}{}^{\alpha}+\tfrac12\,Y_{a\alpha}\,X_{b}{}^{\alpha}\,,\nonumber\\
Z_{a\alpha}&=X_{ab}Y^{b}{}_{\alpha}-Y_{ab}X^{b}{}_{\alpha}-g\,f_{\alpha\beta\gamma}\,Y_{a}{}^{\beta}X^{\gamma}+g\,f_{\alpha\beta\gamma}\,X_{a}{}^{\beta}Y^{\gamma}+X_{a}{}^{\beta}\,Y'_{\beta\alpha}-Y_{a}{}^{\beta}\,X'_{\beta\alpha}\,,\nonumber\\
Z'_{\alpha\beta}&=-2\,g\,f_{\gamma\delta[\alpha}\,Y'^{\gamma}{}_{\beta]}\,X^{\delta}+2\,g\,f_{\gamma\delta[\alpha}\,X'^{\gamma}{}_{\beta]}\,Y^{\delta}+2\,X'_{[\alpha}{}^{\gamma}\,Y'_{|\gamma|\beta]}-X_{a[\alpha}\,Y^{a}{}_{\beta]}\,,
\label{bracketblocks}
\end{align}
and those of the covariant derivative $Y^{\alpha}=\nabla_{\mu}X^{\alpha}+g\,f^{\alpha}{}_{\beta\gamma}\,\fF_{\mu}{}^{\beta}X^{\gamma}$, with the Levi-Civita connection acting on the tensor indices of $X^{\alpha}$, are
\begin{align}
Y_{ab}&=D_{\mu}X_{ab}-\tfrac12\,\fR_{\mu a\alpha}\,X_{b}{}^{\alpha}+\tfrac12\,X_{a\alpha}\,\fR_{\mu b}{}^{\alpha}\,,\nonumber\\
Y_{a\alpha}&=D_{\mu}X_{a\alpha}+g\,f_{\alpha\beta\gamma}\,\fR_{\mu a}{}^{\beta}X^{\gamma}-X_{ab}\,\fR_{\mu}{}^{b}{}_{\alpha}+\fR_{\mu a}{}^{\beta}\,X'_{\beta\alpha}\,,\nonumber\\
Y'_{\alpha\beta}&=D_{\mu}X'_{\alpha\beta}-\fR_{\mu a[\alpha}\,X^{a}{}_{\beta]}\,,
\label{Dblocks}
\end{align}
where $D_{\mu}$ acts as in \eqref{Dcov} on every index displayed: with $\hw_{\mu a}{}^{b}$ on the flat indices and with $g\,f^{\alpha}{}_{\beta\gamma}\fF_{\mu}{}^{\beta}$ on the internal ones, in addition to the Levi-Civita connection on the tensor indices of $X^{\alpha}$. Together with \eqref{Fblocks} and \eqref{covrule} these relations determine the contraction of any two covariant objects of this kind, built from the curvature $\fR_{\mu\nu}{}^{\alpha}$ and its covariant derivatives, as a series in $b$ whose coefficients are polynomials in the curvature \eqref{Rtors}, the three-form and their covariant derivatives. For instance, \eqref{FFmaster} is \eqref{covrule} for two curvatures, and the terms of order $b^{2}$ of $\kappa_{\alpha\beta}\fR_{\mu\rho}{}^{\alpha}\fR_{\nu}{}^{\rho\beta}$ and of $\Sigma_{\mu\nu\rho}$ follow from one more step. The relations \eqref{bracketblocks} and \eqref{Dblocks} are the components of the commutator of two matrices of $\ov{\cH}$ and of the covariant derivative with respect to the connection of the frame $\mathring\cE$, whose components are $\hw_{\mu ab}$, $\fR_{\mu a\alpha}$ and the adjoint action of $\fF_{\mu}{}^{\alpha}$.

\paragraph*{The connection.} The connection $\fF_{\mu}{}^{\alpha}$ itself is not covariant, and in the frame $\mathring\cE$ it contains, in addition to the covariant components, the object
\begin{equation}
\cW_{\mu\ov{\cA}\ov{\cB}}=\partial_{\mu}U_{\ov{\cA}}{}^{\ov{\cC}}\,U_{\ov{\cB}\ov{\cC}}\,,
\label{WU}
\end{equation}
with $U_{\ov{\cA}}{}^{\ov{\cB}}$ the rotation \eqref{Urot}. For $X^{\alpha}=\fF_{\mu}{}^{\alpha}$ the components \eqref{Xblocks} are
\begin{equation}
X_{ab}=\hw_{\mu ab}+\cW_{\mu ab}\,,\qquad X_{a\alpha}=\fR_{\mu a\alpha}+w_{\mu a\alpha}\,,\qquad X'_{\alpha\beta}=\cW'_{\mu\alpha\beta}\,,
\label{Ablocks}
\end{equation}
where $\cW_{\mu ab}$, $w_{\mu a\alpha}$ and $\cW'_{\mu\alpha\beta}$ are the components of \eqref{WU}, in the normalization of \eqref{Xblocks}. They are functions of $\fF_{a}{}^{\alpha}=e^{\mu}{}_{a}\fF_{\mu}{}^{\alpha}=\sqrt2\,\cE^{\alpha}{}_{\un a}$ and of the derivative $\partial_{\mu}\fF_{a}{}^{\alpha}$ of these components. They depend on these through the contractions $\fF_{a\alpha}\fF_{b}{}^{\alpha}$ and $\partial_{\mu}\fF_{a\alpha}\fF_{b}{}^{\alpha}$, which are the supergravity form of the matrix $\chi$ and of the first contraction in \eqref{WZdef}. With the matrix $\chi^{a}{}_{b}=\delta^{a}_{b}+\tfrac12\,\fF^{a}{}_{\alpha}\fF_{b}{}^{\alpha}$, which is $-g^{ac}\chi_{cb}$ in the notation \eqref{flatdict}, and with the indices of its powers raised and lowered with $g_{ab}$, one finds
\begin{equation}
\cW_{\mu ab}=\partial_{\mu}(\chi^{-\frac12})_{a}{}^{c}\,(\chi^{\frac12})_{cb}+\tfrac12\,(\chi^{-\frac12})_{a}{}^{c}\,\partial_{\mu}\fF_{c\alpha}\,\fF_{d}{}^{\alpha}\,(\chi^{-\frac12})^{d}{}_{b}\,,
\end{equation}
and to the order needed here
\begin{align}
\cW_{\mu ab}&=\tfrac12\,\partial_{\mu}\fF_{[a|\alpha|}\,\fF_{b]}{}^{\alpha}-\tfrac3{32}\,\partial_{\mu}\fF_{a\alpha}\,\fF_{c}{}^{\alpha}\,\fF^{c}{}_{\beta}\,\fF_{b}{}^{\beta}+\tfrac1{32}\,\partial_{\mu}\fF_{c\alpha}\,\fF_{a}{}^{\alpha}\,\fF^{c}{}_{\beta}\,\fF_{b}{}^{\beta}\nonumber\\
&\quad-\tfrac1{32}\,\fF_{a\alpha}\,\fF_{c}{}^{\alpha}\,\partial_{\mu}\fF^{c}{}_{\beta}\,\fF_{b}{}^{\beta}+\tfrac3{32}\,\fF_{a\alpha}\,\fF_{c}{}^{\alpha}\,\partial_{\mu}\fF_{b\beta}\,\fF^{c\beta}+O(b^{3})\,,\nonumber\\
w_{\mu a\alpha}&=-\partial_{\mu}\fF_{a\alpha}+\tfrac14\,\fF_{a\beta}\,\fF_{b}{}^{\beta}\,\partial_{\mu}\fF^{b}{}_{\alpha}+\tfrac14\,\partial_{\mu}\fF_{a\beta}\,\fF_{b}{}^{\beta}\,\fF^{b}{}_{\alpha}+O(b^{2})\,,\nonumber\\
\cW'_{\mu\alpha\beta}&=\tfrac12\,\partial_{\mu}\fF_{c[\alpha}\,\fF^{c}{}_{\beta]}-\tfrac3{16}\,\fF_{c\gamma}\,\fF_{d}{}^{\gamma}\,\partial_{\mu}\fF^{c}{}_{[\alpha}\,\fF^{d}{}_{\beta]}+\tfrac1{16}\,\partial_{\mu}\fF_{c\gamma}\,\fF_{d}{}^{\gamma}\,\fF^{c}{}_{[\alpha}\,\fF^{d}{}_{\beta]}+O(b^{2})\,.
\label{Wblocks}
\end{align}
The components of the derivative $Y^{\alpha}=\partial_{\mu}X^{\alpha}$ are the derivative of the components of $X^{\alpha}$ minus the commutator with \eqref{WU},
\begin{align}
Y_{ab}&=\partial_{\mu}X_{ab}-\cW_{\mu ac}X^{c}{}_{b}+X_{ac}\cW_{\mu}{}^{c}{}_{b}+\tfrac12\,w_{\mu a\alpha}\,X_{b}{}^{\alpha}-\tfrac12\,X_{a\alpha}\,w_{\mu b}{}^{\alpha}\,,\nonumber\\
Y_{a\alpha}&=\partial_{\mu}X_{a\alpha}-\cW_{\mu ab}X^{b}{}_{\alpha}-g\,f_{\alpha\beta\gamma}\,w_{\mu a}{}^{\beta}X^{\gamma}-w_{\mu a}{}^{\beta}\,X'_{\beta\alpha}+X_{ab}\,w_{\mu}{}^{b}{}_{\alpha}+X_{a}{}^{\beta}\,\cW'_{\mu\beta\alpha}\,,\nonumber\\
Y'_{\alpha\beta}&=\partial_{\mu}X'_{\alpha\beta}-2\,g\,f_{\gamma\delta[\alpha}\,\cW'_{|\mu|}{}^{\gamma}{}_{\beta]}\,X^{\delta}-2\,\cW'_{\mu[\alpha}{}^{\gamma}\,X'_{|\gamma|\beta]}+w_{\mu a[\alpha}\,X^{a}{}_{\beta]}\,.
\label{pdblocks}
\end{align}
With \eqref{Ablocks}--\eqref{pdblocks} the rule \eqref{covrule} gives the contractions that involve $\fF_{\mu}{}^{\alpha}$. At leading order $\fF_{a\alpha}\fF_{b}{}^{\alpha}=\frac b2\,\omega_{acd}\,\omega_{b}{}^{cd}$ and $\partial_{\mu}\fF_{a\alpha}\fF_{b}{}^{\alpha}=\frac b2\,\partial_{\mu}\omega_{acd}\,\omega_{b}{}^{cd}$ with $\omega_{abc}=e^{\mu}{}_{a}\,\hw_{\mu bc}$, and the next orders reproduce the expansions of $\chi_{\un a\un b}$ and of $D_{C}\cE_{\tilde\mu\un a}\,\cE^{\tilde\mu}{}_{\un b}$ of appendices \ref{app:blocks} and \ref{app:blocks3}, written in terms of the fields with a bar.

\paragraph*{The Chern--Simons terms.} Let $\cA_{\mu\ov{\cA}\ov{\cB}}$ be the antisymmetric object that \eqref{IndexRelation} associates to $\fF_{\mu}{}^{\alpha}$, and $\mathring\cA_{\mu\ov{\cA}\ov{\cB}}$ the one with the components \eqref{Ablocks} without $\cW_{\mu ab}$, $w_{\mu a\alpha}$ and $\cW'_{\mu\alpha\beta}$, with all the indices running over the extended barred space. The last two terms of \eqref{Hhatexact} are $\frac{3}{g^{2}X_{R}}$ times $\cA_{[\mu|\ov{\cA}}{}^{\ov{\cB}}\,\partial_{|\nu}\cA_{\rho]\ov{\cB}}{}^{\ov{\cA}}+\frac23\,\cA_{[\mu|\ov{\cA}}{}^{\ov{\cB}}\cA_{|\nu|\ov{\cB}}{}^{\ov{\cC}}\cA_{|\rho]\ov{\cC}}{}^{\ov{\cA}}$. Since, as in \eqref{Uconn}, $\cA_{\mu\ov{\cA}\ov{\cB}}=U^{\ov{\cC}}{}_{\ov{\cA}}\,U^{\ov{\cD}}{}_{\ov{\cB}}\,\mathring\cA_{\mu\ov{\cC}\ov{\cD}}+U^{\ov{\cC}}{}_{\ov{\cA}}\,\partial_{\mu}U_{\ov{\cC}\ov{\cB}}$,
\begin{align}
\cA_{[\mu|\ov{\cA}}{}^{\ov{\cB}}\,\partial_{|\nu}\cA_{\rho]\ov{\cB}}{}^{\ov{\cA}}+\frac23\,\cA_{[\mu|\ov{\cA}}{}^{\ov{\cB}}\cA_{|\nu|\ov{\cB}}{}^{\ov{\cC}}\cA_{|\rho]\ov{\cC}}{}^{\ov{\cA}}={}&\mathring\cA_{[\mu|\ov{\cA}}{}^{\ov{\cB}}\,\partial_{|\nu}\mathring\cA_{\rho]\ov{\cB}}{}^{\ov{\cA}}+\frac23\,\mathring\cA_{[\mu|\ov{\cA}}{}^{\ov{\cB}}\mathring\cA_{|\nu|\ov{\cB}}{}^{\ov{\cC}}\mathring\cA_{|\rho]\ov{\cC}}{}^{\ov{\cA}}\nonumber\\
&-\partial_{[\mu}\big(\cW_{\nu|\ov{\cA}}{}^{\ov{\cB}}\,\mathring\cA_{|\rho]\ov{\cB}}{}^{\ov{\cA}}\big)-\frac13\,\cW_{[\mu|\ov{\cA}}{}^{\ov{\cB}}\,\cW_{|\nu|\ov{\cB}}{}^{\ov{\cC}}\,\cW_{|\rho]\ov{\cC}}{}^{\ov{\cA}}\,,
\end{align}
with $\cW_{\mu\ov{\cA}\ov{\cB}}$ in \eqref{WU}. In the first term on the right-hand side the Lorentz components give $\hO_{\mu\nu\rho}$, the mixed components give $-\kappa_{\alpha\beta}\fR_{[\mu|a|}{}^{\alpha}D_{\nu}\fR_{\rho]}{}^{a\beta}=-\frac16\Sigma_{\mu\nu\rho}$, and the internal components, which are the adjoint action of $\fF_{\mu}{}^{\alpha}$, give $X_{R}^{-1}$ times the left-hand side, as in \eqref{IndexDecomp2}. Moving this term to the left-hand side produces the factor $\frac b4$, as in \eqref{bdef}, and therefore the term $\frac{3b}{2}\hO_{\mu\nu\rho}$ of \eqref{HhatB}. The last term is the Wess--Zumino term of the rotation. Since $U_{\ov{\cA}}{}^{\ov{\cB}}$ is the exponential of a generator $u_{\ov{\cA}}{}^{\ov{\cB}}$ with only mixed components, it is equal to $-\partial_{[\mu}\int_{0}^{1}dt\,u_{\ov{\cA}}{}^{\ov{\cB}}\,\cW^{(t)}_{\nu|\ov{\cB}}{}^{\ov{\cC}}\,\cW^{(t)}_{|\rho]\ov{\cC}}{}^{\ov{\cA}}$, where $\cW^{(t)}_{\mu\ov{\cA}\ov{\cB}}$ is \eqref{WU} for the rotation generated by $t\,u_{\ov{\cA}}{}^{\ov{\cB}}$, whose expansion starts with six powers of $u_{\ov{\cA}}{}^{\ov{\cB}}$ and three contractions, that is, at order $b^{4}$ in \eqref{HhatB}. The second term is a total derivative, which is absorbed in the two-form and gives the redefinition \eqref{Bredef}. Before the expansion in $b$ it reads
\begin{equation}
b_{\mu\nu}=\bar b_{\mu\nu}+\frac b2\,\Big[\cW_{[\mu|ab|}\,\hw_{\nu]}{}^{ab}+w_{[\mu|a\alpha|}\,\fR_{\nu]}{}^{a\alpha}-g\,f_{\alpha\beta\gamma}\,\cW'_{[\mu}{}^{\alpha\beta}\,\fF_{\nu]}{}^{\gamma}\Big]+O(b^{4})\,.
\label{Bcomp}
\end{equation}
Each term contains at least one contraction, so the redefinition starts at order $b^{2}$. At that order the three terms of \eqref{Bcomp} are evaluated with $\cW_{\mu ab}=\frac12\,\partial_{\mu}\fF_{[a|\alpha|}\fF_{b]}{}^{\alpha}$, $w_{\mu a\alpha}=-\partial_{\mu}\fF_{a\alpha}$, $\cW'_{\mu\alpha\beta}=\frac12\partial_{\mu}\fF_{c[\alpha}\fF^{c}{}_{\beta]}$ and the leading term of \eqref{covrule}, and they give the three terms of \eqref{beta2}.

\paragraph*{The cubic term.} At the next order each contraction in \eqref{Bcomp} is needed to second order, which requires one step of \eqref{covrule} with the components \eqref{Fblocks}, \eqref{bracketblocks}, \eqref{Dblocks}, \eqref{Ablocks} and \eqref{pdblocks}. The result is
\begin{equation}
b^{(3)}_{ab}=\mathfrak b_{ab}-\mathfrak b_{ba}\,,
\end{equation}
with $\mathfrak b_{ab}$ the sum of the $142$ terms listed below. Here $\omega_{abc}$ stands for $e^{\mu}{}_{a}\,\hw_{\mu bc}$, the torsionful spin connection, antisymmetric in the last two indices, $R^{(-)}_{abcd}$ is the curvature \eqref{Rtorsexp}, $\partial_{a}=e^{\mu}{}_{a}\partial_{\mu}$ acts on the components of the object to its right, and $\nabla^{\scriptscriptstyle(-)}_{a}$ is the covariant derivative with the torsionful connection acting on all the indices, $\nabla^{\scriptscriptstyle(-)}_{a}V_{b}=\partial_{a}V_{b}+\omega_{ab}{}^{c}V_{c}$. The flat indices are raised and lowered with $g_{ab}$. At this order the fields can be taken to be the ones with a bar. The terms are grouped by the number of connections, curvatures, three-forms and derivatives. No use has been made of the Bianchi identities, of the commutator of two derivatives or of the freedom to add covariant terms and gauge transformations, so the list is not minimal. In the same notation \eqref{beta2} is $b^{(2)}_{ab}=\mathfrak b^{(2)}_{ab}-\mathfrak b^{(2)}_{ba}$ with $\mathfrak b^{(2)}_{ab}=\tfrac18\partial_{a}\omega_{cde}R^{(-)c}{}_{b}{}^{de}-\tfrac1{16}\omega_{cde}\,\omega_{b}{}^{c}{}_{f}\,\partial_{a}\omega^{fde}+\tfrac18\omega_{cde}\,\omega_{b}{}^{d}{}_{f}\,\partial_{a}\omega^{cef}$.

{\small
\paragraph*{Terms with 2 curvatures and 2 derivatives (2 terms).}\nopagebreak
\begin{flushleft}\scriptsize
$-\tfrac{1}{16}\Dm_{a}R^{(-)}_{cdef}\,\Dm_{b}R^{(-)cdef}\,$ $+\tfrac{1}{16}\Dm_{a}R^{(-)}_{cdef}\,\Dmu{d}R^{(-)c}{}_{b}{}^{ef}\,$
\end{flushleft}
\paragraph*{Terms with 1 connection, 1 curvature and 3 derivatives (2 terms).}\nopagebreak
\begin{flushleft}\scriptsize
$+\tfrac{1}{16}\partial_{a}\partial_{c}\omega_{def}\,\Dm_{b}R^{(-)cdef}\,$ $+\tfrac{1}{16}\partial_{a}\partial_{c}\omega_{def}\,\Dmu{c}R^{(-)d}{}_{b}{}^{ef}\,$
\end{flushleft}
\paragraph*{Terms with 2 curvatures, 1 three-form and 1 derivative (1 term).}\nopagebreak
\begin{flushleft}\scriptsize
$-\tfrac{1}{16}\hat H_{cdb}\,R^{(-)c}{}_{efg}\,\Dm_{a}R^{(-)defg}\,$
\end{flushleft}
\paragraph*{Terms with 1 connection, 1 curvature, 1 three-form and 2 derivatives (1 term).}\nopagebreak
\begin{flushleft}\scriptsize
$-\tfrac{1}{16}\hat H_{cdb}\,\partial_{a}\partial^{c}\omega_{efg}\,R^{(-)defg}\,$
\end{flushleft}
\paragraph*{Terms with 1 connection, 2 curvatures and 1 derivative (12 terms).}\nopagebreak
\begin{flushleft}\scriptsize
$-\tfrac{1}{8}\omega_{acd}\,R^{(-)c}{}_{efg}\,\Dm_{b}R^{(-)defg}\,$ $-\tfrac{1}{16}\omega_{acd}\,R^{(-)c}{}_{efg}\,\Dmu{d}R^{(-)e}{}_{b}{}^{fg}\,$ $+\tfrac{1}{16}\omega_{acd}\,R^{(-)c}{}_{efg}\,\Dmu{e}R^{(-)d}{}_{b}{}^{fg}\,$ $-\tfrac{1}{8}\omega_{acd}\,R^{(-)}_{ef}{}^{c}{}_{g}\,\Dm_{b}R^{(-)efdg}\,$ $+\tfrac{1}{8}\omega_{acd}\,R^{(-)}_{ef}{}^{c}{}_{g}\,\Dmu{f}R^{(-)e}{}_{b}{}^{dg}\,$ $-\tfrac{1}{16}\omega_{bcd}\,R^{(-)c}{}_{efg}\,\Dm_{a}R^{(-)defg}\,$ $-\tfrac{1}{16}\omega_{bcd}\,R^{(-)}_{ef}{}^{c}{}_{g}\,\Dm_{a}R^{(-)efdg}\,$ $-\tfrac{1}{32}\omega_{cde}\,R^{(-)d}{}_{bfg}\,\Dm_{a}R^{(-)cefg}\,$ $-\tfrac{1}{16}\omega_{cde}\,R^{(-)}_{fb}{}^{d}{}_{g}\,\Dm_{a}R^{(-)cfeg}\,$ $+\tfrac{1}{32}\partial_{a}\omega_{cde}\,R^{(-)cd}{}_{fg}\,R^{(-)e}{}_{b}{}^{fg}\,$ $+\tfrac{3}{16}\partial_{a}\omega_{cde}\,R^{(-)c}{}_{f}{}^{d}{}_{g}\,R^{(-)f}{}_{b}{}^{eg}\,$ $-\tfrac{1}{16}\partial_{a}\omega_{cde}\,R^{(-)}_{fg}{}^{de}\,R^{(-)f}{}_{b}{}^{cg}\,$
\end{flushleft}
\paragraph*{Terms with 2 connections, 1 curvature and 2 derivatives (22 terms).}\nopagebreak
\begin{flushleft}\scriptsize
$-\tfrac{1}{32}\omega_{bcd}\,\partial_{a}\partial^{c}\omega_{efg}\,R^{(-)defg}\,$ $+\tfrac{1}{32}\omega_{bcd}\,\partial_{a}\partial_{e}\omega^{c}{}_{fg}\,R^{(-)defg}\,$ $-\tfrac{1}{16}\omega_{bcd}\,\partial_{a}\partial_{e}\omega_{f}{}^{c}{}_{g}\,R^{(-)efdg}\,$ $+\tfrac{1}{32}\omega_{bcd}\,\partial^{c}\omega_{efg}\,\Dm_{a}R^{(-)defg}\,$ $-\tfrac{1}{32}\omega_{bcd}\,\partial_{e}\omega^{c}{}_{fg}\,\Dm_{a}R^{(-)defg}\,$ $+\tfrac{1}{16}\omega_{bcd}\,\partial_{e}\omega_{f}{}^{c}{}_{g}\,\Dm_{a}R^{(-)efdg}\,$ $-\tfrac{1}{16}\omega_{cde}\,\partial_{a}\omega^{d}{}_{fg}\,\Dm_{b}R^{(-)cefg}\,$ $-\tfrac{1}{16}\omega_{cde}\,\partial_{a}\omega^{d}{}_{fg}\,\Dmu{c}R^{(-)e}{}_{b}{}^{fg}\,$ $-\tfrac{1}{8}\omega_{cde}\,\partial_{a}\omega_{f}{}^{d}{}_{g}\,\Dm_{b}R^{(-)cfeg}\,$ $-\tfrac{1}{8}\omega_{cde}\,\partial_{a}\omega_{f}{}^{d}{}_{g}\,\Dmu{c}R^{(-)f}{}_{b}{}^{eg}\,$ $-\tfrac{1}{32}\omega_{cde}\,\partial_{a}\partial^{c}\omega^{d}{}_{fg}\,R^{(-)e}{}_{b}{}^{fg}\,$ $-\tfrac{1}{16}\omega_{cde}\,\partial_{a}\partial^{c}\omega_{f}{}^{d}{}_{g}\,R^{(-)f}{}_{b}{}^{eg}\,$ $-\tfrac{1}{16}\omega_{cde}\,\partial_{a}\partial_{f}\omega^{cd}{}_{g}\,R^{(-)f}{}_{b}{}^{eg}\,$ $-\tfrac{1}{32}\omega_{cde}\,\partial_{a}\partial_{f}\omega_{g}{}^{de}\,R^{(-)f}{}_{b}{}^{cg}\,$ $-\tfrac{1}{32}\omega_{cde}\,\partial_{b}\omega^{d}{}_{fg}\,\Dm_{a}R^{(-)cefg}\,$ $-\tfrac{1}{16}\omega_{cde}\,\partial_{b}\omega_{f}{}^{d}{}_{g}\,\Dm_{a}R^{(-)cfeg}\,$ $+\tfrac{1}{32}\partial_{a}\omega_{cde}\,\partial_{b}\omega^{d}{}_{fg}\,R^{(-)cefg}\,$ $+\tfrac{1}{16}\partial_{a}\omega_{cde}\,\partial_{b}\omega_{f}{}^{d}{}_{g}\,R^{(-)cfeg}\,$ $+\tfrac{1}{32}\partial_{a}\omega_{cde}\,\partial^{c}\omega^{d}{}_{fg}\,R^{(-)e}{}_{b}{}^{fg}\,$ $+\tfrac{1}{16}\partial_{a}\omega_{cde}\,\partial^{c}\omega_{f}{}^{d}{}_{g}\,R^{(-)f}{}_{b}{}^{eg}\,$ $+\tfrac{1}{16}\partial_{a}\omega_{cde}\,\partial_{f}\omega^{cd}{}_{g}\,R^{(-)f}{}_{b}{}^{eg}\,$ $+\tfrac{1}{32}\partial_{a}\omega_{cde}\,\partial_{f}\omega_{g}{}^{de}\,R^{(-)f}{}_{b}{}^{cg}\,$
\end{flushleft}
\paragraph*{Terms with 3 connections and 3 derivatives (7 terms).}\nopagebreak
\begin{flushleft}\scriptsize
$-\tfrac{1}{32}\omega_{bcd}\,\partial^{c}\omega_{efg}\,\partial_{a}\partial^{d}\omega^{efg}\,$ $-\tfrac{1}{32}\omega_{bcd}\,\partial_{e}\omega^{c}{}_{fg}\,\partial_{a}\partial^{e}\omega^{dfg}\,$ $-\tfrac{1}{16}\omega_{bcd}\,\partial_{e}\omega_{f}{}^{c}{}_{g}\,\partial_{a}\partial^{e}\omega^{fdg}\,$ $+\tfrac{1}{32}\omega_{cde}\,\partial_{b}\omega^{d}{}_{fg}\,\partial_{a}\partial^{c}\omega^{efg}\,$ $+\tfrac{1}{16}\omega_{cde}\,\partial_{b}\omega_{f}{}^{d}{}_{g}\,\partial_{a}\partial^{c}\omega^{feg}\,$ $+\tfrac{1}{32}\partial_{a}\omega_{cde}\,\partial^{c}\omega^{d}{}_{fg}\,\partial_{b}\omega^{efg}\,$ $+\tfrac{1}{16}\partial_{a}\omega_{cde}\,\partial^{c}\omega_{f}{}^{d}{}_{g}\,\partial_{b}\omega^{feg}\,$
\end{flushleft}
\paragraph*{Terms with 1 connection, 2 curvatures, 1 three-form and 0 derivatives (3 terms).}\nopagebreak
\begin{flushleft}\scriptsize
$-\tfrac{1}{16}\hat H_{cdb}\,\omega_{a}{}^{c}{}_{e}\,R^{(-)d}{}_{fgh}\,R^{(-)efgh}\,$ $+\tfrac{1}{16}\hat H_{cdb}\,\omega_{aef}\,R^{(-)ce}{}_{gh}\,R^{(-)dfgh}\,$ $+\tfrac{1}{8}\hat H_{cdb}\,\omega_{aef}\,R^{(-)c}{}_{g}{}^{e}{}_{h}\,R^{(-)dgfh}\,$
\end{flushleft}
\paragraph*{Terms with 2 connections, 1 curvature, 1 three-form and 1 derivative (2 terms).}\nopagebreak
\begin{flushleft}\scriptsize
$\tfrac{1}{16}\hat H_{cdb}\,\omega^{c}{}_{ef}\,\partial_{a}\omega^{e}{}_{gh}\,R^{(-)dfgh}\,$ $+\tfrac{1}{8}\hat H_{cdb}\,\omega^{c}{}_{ef}\,\partial_{a}\omega_{g}{}^{e}{}_{h}\,R^{(-)dgfh}\,$
\end{flushleft}
\paragraph*{Terms with 2 connections, 2 curvatures and 0 derivatives (13 terms).}\nopagebreak
\begin{flushleft}\scriptsize
$-\tfrac{1}{16}\omega_{acd}\,\omega_{b}{}^{c}{}_{e}\,R^{(-)d}{}_{fgh}\,R^{(-)efgh}\,$ $-\tfrac{1}{16}\omega_{acd}\,\omega_{b}{}^{c}{}_{e}\,R^{(-)}_{fg}{}^{d}{}_{h}\,R^{(-)fgeh}\,$ $+\tfrac{1}{16}\omega_{acd}\,\omega_{bef}\,R^{(-)ce}{}_{gh}\,R^{(-)dfgh}\,$ $+\tfrac{1}{8}\omega_{acd}\,\omega_{bef}\,R^{(-)c}{}_{g}{}^{e}{}_{h}\,R^{(-)dgfh}\,$ $+\tfrac{1}{8}\omega_{acd}\,\omega_{bef}\,R^{(-)e}{}_{g}{}^{c}{}_{h}\,R^{(-)fgdh}\,$ $+\tfrac{1}{16}\omega_{acd}\,\omega_{bef}\,R^{(-)}_{gh}{}^{ce}\,R^{(-)ghdf}\,$ $+\tfrac{1}{32}\omega_{cde}\,\omega_{a}{}^{c}{}_{f}\,R^{(-)df}{}_{gh}\,R^{(-)e}{}_{b}{}^{gh}\,$ $-\tfrac{1}{16}\omega_{cde}\,\omega_{a}{}^{c}{}_{f}\,R^{(-)f}{}_{g}{}^{d}{}_{h}\,R^{(-)g}{}_{b}{}^{eh}\,$ $-\tfrac{1}{32}\omega_{cde}\,\omega_{a}{}^{d}{}_{f}\,R^{(-)cf}{}_{gh}\,R^{(-)e}{}_{b}{}^{gh}\,$ $-\tfrac{1}{16}\omega_{cde}\,\omega_{a}{}^{d}{}_{f}\,R^{(-)c}{}_{g}{}^{f}{}_{h}\,R^{(-)g}{}_{b}{}^{eh}\,$ $+\tfrac{1}{16}\omega_{cde}\,\omega_{afg}\,R^{(-)cdf}{}_{h}\,R^{(-)e}{}_{b}{}^{gh}\,$ $+\tfrac{1}{16}\omega_{cde}\,\omega_{afg}\,R^{(-)cfd}{}_{h}\,R^{(-)g}{}_{b}{}^{eh}\,$ $+\tfrac{1}{16}\omega_{cde}\,\omega_{afg}\,R^{(-)c}{}_{h}{}^{df}\,R^{(-)h}{}_{b}{}^{eg}\,$
\end{flushleft}
\paragraph*{Terms with 3 connections, 1 curvature and 1 derivative (36 terms).}\nopagebreak
\begin{flushleft}\scriptsize
$+\tfrac{1}{32}\omega_{acd}\,\omega_{b}{}^{c}{}_{e}\,\partial^{e}\omega_{fgh}\,R^{(-)dfgh}\,$ $-\tfrac{1}{32}\omega_{acd}\,\omega_{b}{}^{c}{}_{e}\,\partial_{f}\omega^{e}{}_{gh}\,R^{(-)dfgh}\,$ $+\tfrac{1}{16}\omega_{acd}\,\omega_{b}{}^{c}{}_{e}\,\partial_{f}\omega_{g}{}^{e}{}_{h}\,R^{(-)fgdh}\,$ $-\tfrac{1}{32}\omega_{acd}\,\omega_{bef}\,\partial^{c}\omega^{e}{}_{gh}\,R^{(-)dfgh}\,$ $-\tfrac{1}{16}\omega_{acd}\,\omega_{bef}\,\partial^{c}\omega_{g}{}^{e}{}_{h}\,R^{(-)dgfh}\,$ $+\tfrac{1}{32}\omega_{acd}\,\omega_{bef}\,\partial^{e}\omega^{c}{}_{gh}\,R^{(-)dfgh}\,$ $-\tfrac{1}{16}\omega_{acd}\,\omega_{bef}\,\partial^{e}\omega_{g}{}^{c}{}_{h}\,R^{(-)fgdh}\,$ $+\tfrac{1}{16}\omega_{acd}\,\omega_{bef}\,\partial_{g}\omega^{ce}{}_{h}\,R^{(-)dgfh}\,$ $+\tfrac{1}{16}\omega_{acd}\,\omega_{bef}\,\partial_{g}\omega^{ec}{}_{h}\,R^{(-)fgdh}\,$ $-\tfrac{1}{16}\omega_{acd}\,\omega_{bef}\,\partial_{g}\omega_{h}{}^{ce}\,R^{(-)ghdf}\,$ $-\tfrac{1}{32}\omega_{cde}\,\omega_{a}{}^{c}{}_{f}\,\partial_{b}\omega^{d}{}_{gh}\,R^{(-)efgh}\,$ $+\tfrac{1}{16}\omega_{cde}\,\omega_{a}{}^{c}{}_{f}\,\partial_{b}\omega_{g}{}^{d}{}_{h}\,R^{(-)fgeh}\,$ $-\tfrac{1}{32}\omega_{cde}\,\omega_{a}{}^{d}{}_{f}\,\partial_{b}\omega^{e}{}_{gh}\,R^{(-)cfgh}\,$ $-\tfrac{1}{16}\omega_{cde}\,\omega_{a}{}^{d}{}_{f}\,\partial_{b}\omega_{g}{}^{e}{}_{h}\,R^{(-)cgfh}\,$ $+\tfrac{1}{16}\omega_{cde}\,\omega_{afg}\,\partial_{b}\omega^{df}{}_{h}\,R^{(-)cegh}\,$ $+\tfrac{1}{16}\omega_{cde}\,\omega_{afg}\,\partial_{b}\omega^{fd}{}_{h}\,R^{(-)cgeh}\,$ $+\tfrac{1}{16}\omega_{cde}\,\omega_{afg}\,\partial_{b}\omega_{h}{}^{df}\,R^{(-)cheg}\,$ $-\tfrac{1}{16}\omega_{cde}\,\omega_{b}{}^{c}{}_{f}\,\partial_{a}\omega^{d}{}_{gh}\,R^{(-)efgh}\,$ $+\tfrac{1}{8}\omega_{cde}\,\omega_{b}{}^{c}{}_{f}\,\partial_{a}\omega_{g}{}^{d}{}_{h}\,R^{(-)fgeh}\,$ $-\tfrac{1}{16}\omega_{cde}\,\omega_{b}{}^{d}{}_{f}\,\partial_{a}\omega^{e}{}_{gh}\,R^{(-)cfgh}\,$ $+\tfrac{1}{32}\omega_{cde}\,\omega_{b}{}^{d}{}_{f}\,\partial_{a}\omega^{f}{}_{gh}\,R^{(-)cegh}\,$ $-\tfrac{1}{8}\omega_{cde}\,\omega_{b}{}^{d}{}_{f}\,\partial_{a}\omega_{g}{}^{e}{}_{h}\,R^{(-)cgfh}\,$ $+\tfrac{1}{16}\omega_{cde}\,\omega_{b}{}^{d}{}_{f}\,\partial_{a}\omega_{g}{}^{f}{}_{h}\,R^{(-)cgeh}\,$ $+\tfrac{1}{16}\omega_{cde}\,\omega_{bfg}\,\partial_{a}\omega^{df}{}_{h}\,R^{(-)cegh}\,$ $+\tfrac{1}{16}\omega_{cde}\,\omega_{bfg}\,\partial_{a}\omega^{fd}{}_{h}\,R^{(-)cgeh}\,$ $+\tfrac{1}{16}\omega_{cde}\,\omega_{bfg}\,\partial_{a}\omega_{h}{}^{df}\,R^{(-)cheg}\,$ $-\tfrac{1}{32}\omega_{cde}\,\omega^{cd}{}_{f}\,\partial_{a}\omega^{e}{}_{gh}\,R^{(-)f}{}_{b}{}^{gh}\,$ $-\tfrac{1}{16}\omega_{cde}\,\omega^{cd}{}_{f}\,\partial_{a}\omega_{g}{}^{e}{}_{h}\,R^{(-)g}{}_{b}{}^{fh}\,$ $+\tfrac{1}{8}\omega_{cde}\,\omega^{c}{}_{fg}\,\partial_{a}\omega^{df}{}_{h}\,R^{(-)e}{}_{b}{}^{gh}\,$ $-\tfrac{1}{64}\omega_{cde}\,\omega^{c}{}_{fg}\,\partial_{a}\omega_{h}{}^{de}\,R^{(-)h}{}_{b}{}^{fg}\,$ $+\tfrac{1}{16}\omega_{cde}\,\omega^{c}{}_{fg}\,\partial_{a}\omega_{h}{}^{df}\,R^{(-)h}{}_{b}{}^{eg}\,$ $+\tfrac{1}{32}\omega_{cde}\,\omega^{d}{}_{fg}\,\partial_{a}\omega_{h}{}^{fg}\,R^{(-)c}{}_{b}{}^{eh}\,$ $-\tfrac{1}{64}\omega_{cde}\,\omega_{f}{}^{de}\,\partial_{a}\omega^{c}{}_{gh}\,R^{(-)f}{}_{b}{}^{gh}\,$ $-\tfrac{1}{16}\omega_{cde}\,\omega_{f}{}^{d}{}_{g}\,\partial_{a}\omega^{ce}{}_{h}\,R^{(-)f}{}_{b}{}^{gh}\,$ $+\tfrac{1}{16}\omega_{cde}\,\omega_{fgh}\,\partial_{a}\omega^{cdg}\,R^{(-)f}{}_{b}{}^{eh}\,$ $-\tfrac{1}{32}\omega_{cde}\,\omega_{fgh}\,\partial_{a}\omega^{dgh}\,R^{(-)c}{}_{b}{}^{ef}\,$
\end{flushleft}
\paragraph*{Terms with 4 connections and 2 derivatives (29 terms).}\nopagebreak
\begin{flushleft}\scriptsize
$\tfrac{1}{64}\omega_{cde}\,\omega_{b}{}^{c}{}_{f}\,\partial_{a}\omega_{g}{}^{f}{}_{h}\,\partial^{g}\omega^{hde}\,$ $+\tfrac{3}{64}\omega_{cde}\,\omega_{b}{}^{c}{}_{f}\,\partial^{f}\omega^{d}{}_{gh}\,\partial_{a}\omega^{egh}\,$ $+\tfrac{3}{32}\omega_{cde}\,\omega_{b}{}^{c}{}_{f}\,\partial^{f}\omega_{g}{}^{d}{}_{h}\,\partial_{a}\omega^{geh}\,$ $+\tfrac{3}{64}\omega_{cde}\,\omega_{b}{}^{d}{}_{f}\,\partial_{a}\omega^{e}{}_{gh}\,\partial^{c}\omega^{fgh}\,$ $+\tfrac{3}{32}\omega_{cde}\,\omega_{b}{}^{d}{}_{f}\,\partial_{a}\omega_{g}{}^{e}{}_{h}\,\partial^{c}\omega^{gfh}\,$ $-\tfrac{1}{64}\omega_{cde}\,\omega_{b}{}^{d}{}_{f}\,\partial^{c}\omega^{e}{}_{gh}\,\partial_{a}\omega^{fgh}\,$ $-\tfrac{1}{32}\omega_{cde}\,\omega_{b}{}^{d}{}_{f}\,\partial^{c}\omega_{g}{}^{e}{}_{h}\,\partial_{a}\omega^{gfh}\,$ $-\tfrac{1}{32}\omega_{cde}\,\omega_{b}{}^{d}{}_{f}\,\partial_{g}\omega^{ce}{}_{h}\,\partial_{a}\omega^{gfh}\,$ $-\tfrac{1}{64}\omega_{cde}\,\omega_{bfg}\,\partial_{a}\omega^{fc}{}_{h}\,\partial^{g}\omega^{hde}\,$ $-\tfrac{1}{16}\omega_{cde}\,\omega_{bfg}\,\partial^{c}\omega^{df}{}_{h}\,\partial_{a}\omega^{egh}\,$ $-\tfrac{1}{16}\omega_{cde}\,\omega_{bfg}\,\partial^{c}\omega^{fd}{}_{h}\,\partial_{a}\omega^{geh}\,$ $-\tfrac{1}{16}\omega_{cde}\,\omega_{bfg}\,\partial^{c}\omega_{h}{}^{df}\,\partial_{a}\omega^{heg}\,$ $+\tfrac{1}{32}\omega_{cde}\,\omega_{bfg}\,\partial^{f}\omega^{cd}{}_{h}\,\partial_{a}\omega^{geh}\,$ $+\tfrac{1}{32}\omega_{cde}\,\omega_{bfg}\,\partial_{h}\omega^{cdf}\,\partial_{a}\omega^{heg}\,$ $+\tfrac{1}{64}\omega_{cde}\,\omega_{bfg}\,\partial_{h}\omega^{fde}\,\partial_{a}\omega^{hcg}\,$ $-\tfrac{1}{32}\omega_{cde}\,\omega^{cd}{}_{f}\,\partial_{a}\omega^{e}{}_{gh}\,\partial_{b}\omega^{fgh}\,$ $-\tfrac{1}{16}\omega_{cde}\,\omega^{cd}{}_{f}\,\partial_{a}\omega_{g}{}^{e}{}_{h}\,\partial_{b}\omega^{gfh}\,$ $+\tfrac{1}{8}\omega_{cde}\,\omega^{c}{}_{fg}\,\partial_{a}\omega^{df}{}_{h}\,\partial_{b}\omega^{egh}\,$ $+\tfrac{1}{16}\omega_{cde}\,\omega^{c}{}_{fg}\,\partial_{a}\omega_{h}{}^{df}\,\partial_{b}\omega^{heg}\,$ $+\tfrac{1}{64}\omega_{cde}\,\omega^{d}{}_{fg}\,\omega_{b}{}^{c}{}_{h}\,\partial_{a}\partial^{h}\omega^{efg}\,$ $+\tfrac{1}{64}\omega_{cde}\,\omega^{d}{}_{fg}\,\omega_{b}{}^{e}{}_{h}\,\partial_{a}\partial^{c}\omega^{hfg}\,$ $-\tfrac{1}{64}\omega_{cde}\,\omega^{d}{}_{fg}\,\partial_{a}\omega^{ce}{}_{h}\,\partial_{b}\omega^{hfg}\,$ $+\tfrac{1}{32}\omega_{cde}\,\omega_{f}{}^{d}{}_{g}\,\omega_{b}{}^{c}{}_{h}\,\partial_{a}\partial^{h}\omega^{feg}\,$ $-\tfrac{1}{32}\omega_{cde}\,\omega_{f}{}^{d}{}_{g}\,\omega_{b}{}^{e}{}_{h}\,\partial_{a}\partial^{c}\omega^{fgh}\,$ $+\tfrac{1}{32}\omega_{cde}\,\omega_{f}{}^{d}{}_{g}\,\partial_{a}\omega^{ce}{}_{h}\,\partial_{b}\omega^{fgh}\,$ $-\tfrac{1}{64}\omega_{cde}\,\omega_{fgh}\,\omega_{b}{}^{cg}\,\partial_{a}\partial^{f}\omega^{hde}\,$ $+\tfrac{1}{32}\omega_{cde}\,\omega_{fgh}\,\omega_{b}{}^{dg}\,\partial_{a}\partial^{f}\omega^{ceh}\,$ $-\tfrac{1}{64}\omega_{cde}\,\omega_{fgh}\,\partial_{a}\omega^{cdf}\,\partial_{b}\omega^{egh}\,$ $-\tfrac{1}{32}\omega_{cde}\,\omega_{fgh}\,\partial_{a}\omega^{cdg}\,\partial_{b}\omega^{feh}\,$
\end{flushleft}
\paragraph*{Terms with 5 connections and 1 derivative (12 terms).}\nopagebreak
\begin{flushleft}\scriptsize
$+\tfrac{1}{64}\omega_{cde}\,\omega^{cd}{}_{f}\,\omega^{e}{}_{gh}\,\omega_{b}{}^{f}{}_{i}\,\partial_{a}\omega^{igh}\,$ $-\tfrac{1}{32}\omega_{cde}\,\omega^{cd}{}_{f}\,\omega_{g}{}^{e}{}_{h}\,\omega_{b}{}^{f}{}_{i}\,\partial_{a}\omega^{ghi}\,$ $-\tfrac{1}{64}\omega_{cde}\,\omega^{cd}{}_{f}\,\omega_{ghi}\,\omega_{b}{}^{eg}\,\partial_{a}\omega^{fhi}\,$ $-\tfrac{1}{32}\omega_{cde}\,\omega^{cd}{}_{f}\,\omega_{ghi}\,\omega_{b}{}^{eh}\,\partial_{a}\omega^{gfi}\,$ $+\tfrac{1}{32}\omega_{cde}\,\omega^{c}{}_{fg}\,\omega^{d}{}_{hi}\,\omega_{b}{}^{ef}\,\partial_{a}\omega^{ghi}\,$ $-\tfrac{3}{128}\omega_{cde}\,\omega^{c}{}_{fg}\,\omega_{h}{}^{de}\,\omega_{b}{}^{f}{}_{i}\,\partial_{a}\omega^{hgi}\,$ $+\tfrac{3}{256}\omega_{cde}\,\omega^{c}{}_{fg}\,\omega_{h}{}^{de}\,\omega_{b}{}^{h}{}_{i}\,\partial_{a}\omega^{ifg}\,$ $+\tfrac{1}{16}\omega_{cde}\,\omega^{c}{}_{fg}\,\omega_{h}{}^{d}{}_{i}\,\omega_{b}{}^{ef}\,\partial_{a}\omega^{hgi}\,$ $-\tfrac{1}{128}\omega_{cde}\,\omega^{c}{}_{fg}\,\omega_{h}{}^{d}{}_{i}\,\omega_{b}{}^{ei}\,\partial_{a}\omega^{hfg}\,$ $+\tfrac{1}{32}\omega_{cde}\,\omega^{d}{}_{fg}\,\omega_{h}{}^{e}{}_{i}\,\omega_{b}{}^{ch}\,\partial_{a}\omega^{ifg}\,$ $-\tfrac{1}{256}\omega_{cde}\,\omega_{f}{}^{de}\,\omega_{ghi}\,\omega_{b}{}^{cg}\,\partial_{a}\omega^{fhi}\,$ $-\tfrac{1}{16}\omega_{cde}\,\omega_{f}{}^{d}{}_{g}\,\omega_{h}{}^{e}{}_{i}\,\omega_{b}{}^{cf}\,\partial_{a}\omega^{hgi}\,$
\end{flushleft}
}

\section{Intermediate steps for the cosmological ansatz}
\label{sec:cosmosteps}

The coefficients \eqref{cosmoresult} can be reproduced with the following steps. We write $\langle f\rangle\equiv\sum_{i}f(H_{i},\cD H_{i},\dots)$ for a sum over the spatial directions, and we denote by $\cL_{k}^{\rm cosm}$ the reduction of $\cR^{(k,0)}$, so that $e^{-2d}\,\cR^{(k,0)}\to n\,e^{-\Phi}\cL_{k}^{\rm cosm}$.

\paragraph*{Surviving terms.} On \eqref{ansatz} the only flat derivatives are $D_{\un0}=D_{\ov0}=\frac{1}{\sqrt2}\cD$, with $\cD=n^{-1}\partial_{t}$, and the only fluxes are \eqref{cosmofluxes}. A totally unbarred or a totally barred flux would need two equal spatial indices, so every term that contains $F_{\un a\un b\un c}$ vanishes, and so do many of the remaining ones, in which a time index is contracted with a spatial one. The number of terms that have to be evaluated is given in table \ref{tab:cosmoterms}.
\begin{table}[t]
\centering
\begin{tabular}{lccc}
\toprule
 & terms & without $F_{\un a\un b\un c}$ & non-vanishing on \eqref{ansatz}\\
\midrule
$\cR^{(1,0)}$ & $14$ & $12$ & $5$\\
$\cR^{(2,0)}$ & $224$ & $177$ & $38$\\
$\cR^{(3,0)}$ & $9688$ & $7157$ & $669$\\
\bottomrule
\end{tabular}
\caption{Number of terms of the Lagrangians that contribute on the cosmological ansatz.}
\label{tab:cosmoterms}
\end{table}

\paragraph*{First order.} In the basis used here the Lagrangian of \cite{MN} is, with the conventions of appendix \ref{app:gs3} for the position of the indices,
\begin{align}
\cR^{(1,0)}={}&-F_{\un c}F_{\un d}F^{\un c}{}_{\ov p\ov q}F^{\un d\ov q\ov p}+\tfrac{3}{2}F_{\un c}F^{\un c}{}_{\ov p\ov q}D_{\un d}F^{\un d\ov q\ov p}-\tfrac{1}{2}D_{\un c}F^{\un c}{}_{\ov p\ov q}D_{\un d}F^{\un d\ov q\ov p}+\tfrac{1}{2}F_{\un d}D_{\un c}F^{\un d}{}_{\ov p\ov q}F^{\un c\ov q\ov p}\nonumber\\
&-F_{\un e\ov c\un c}F^{\un e\ov c}{}_{\un d}F^{\un c}{}_{\ov p\ov q}F^{\un d\ov q\ov p}-\tfrac{3}{2}F_{\un d\ov c\un c}F^{\un c}{}_{\ov p\ov q}D^{\ov c}F^{\un d\ov q\ov p}-\tfrac{1}{2}D_{\ov c}F_{\un c\ov p\ov q}D^{\ov c}F^{\un c\ov q\ov p}\nonumber\\
&+\tfrac{4}{3}F_{\un e\un c\un d}F^{\un c}{}_{\ov p\ov q}F^{\un d\ov q}{}_{\ov r}F^{\un e\ov r\ov p}+4D_{\un c}F_{\un d\ov p\ov q}F^{\un d\ov q}{}_{\ov r}F^{\un c\ov r\ov p}\label{R10}\\
&-F_{\un c\ov p\ov q}F^{\un c\ov q}{}_{\ov r}F_{\un d}{}^{\ov r}{}_{\ov s}F^{\un d\ov s\ov p}+F_{\un c\ov p\ov q}F_{\un d}{}^{\ov q}{}_{\ov r}F^{\un c\ov r}{}_{\ov s}F^{\un d\ov s\ov p}\nonumber\\
&-\tfrac{1}{2}F_{\un c\un d\un e}F^{\un c}{}_{\ov p\ov q}D^{\un d}F^{\un e\ov q\ov p}+\tfrac{1}{2}D_{\un c}F_{\un d\ov p\ov q}D^{\un c}F^{\un d\ov q\ov p}-\tfrac{1}{2}D_{\un c}F_{\un d\ov p\ov q}D^{\un d}F^{\un c\ov q\ov p}\,.\nonumber
\end{align}
Five of its terms do not vanish on \eqref{ansatz},
\begin{align}
-F_{\un e\ov c\un c}F^{\un e\ov c}{}_{\un d}F^{\un c}{}_{\ov p\ov q}F^{\un d\ov q\ov p}&\to -\tfrac12\langle H^{4}\rangle\,,\nonumber\\
-\tfrac{1}{2}D_{\ov c}F_{\un c\ov p\ov q}D^{\ov c}F^{\un c\ov q\ov p}&\to -\tfrac14\langle(\cD H)^{2}\rangle\,,\nonumber\\
-F_{\un c\ov p\ov q}F^{\un c\ov q}{}_{\ov r}F_{\un d}{}^{\ov r}{}_{\ov s}F^{\un d\ov s\ov p}&\to -\tfrac14\langle H^{2}\rangle^{2}-\tfrac14\langle H^{4}\rangle\,,\nonumber\\
+F_{\un c\ov p\ov q}F_{\un d}{}^{\ov q}{}_{\ov r}F^{\un c\ov r}{}_{\ov s}F^{\un d\ov s\ov p}&\to +\tfrac12\langle H^{4}\rangle\,,\nonumber\\
+\tfrac{1}{2}D_{\un c}F_{\un d\ov p\ov q}D^{\un c}F^{\un d\ov q\ov p}&\to -\tfrac14\langle(\cD H)^{2}\rangle\,.\label{fiveterms}
\end{align}
and their sum is
\begin{equation}
\cL_{1}^{\rm cosm}=-\frac14\Big[\langle H^{2}\rangle^{2}+\langle H^{4}\rangle+2\,\langle(\cD H)^{2}\rangle\Big]\,.
\label{L1cosm}
\end{equation}

\paragraph*{Second and cubic order.} The same evaluation of the $38$ and of the $669$ terms of table \ref{tab:cosmoterms}, with the Lagrangians of appendices \ref{app:R2} and \ref{app:actions}, gives
\begin{align}
\cL_{2}^{\rm cosm}={}&-\tfrac{1}{2}\langle H^{3}\cD^{2}H\rangle-\tfrac{1}{2}\langle H^{2}(\cD H)^{2}\rangle+\tfrac{1}{4}\langle (\cD^{2}H)^{2}\rangle\nonumber\\
&+\langle H\cD H\rangle^{2}+\tfrac{1}{2}\langle H^{2}\rangle\langle H^{4}\rangle+\tfrac{3}{4}\langle H^{2}\rangle\langle (\cD H)^{2}\rangle\nonumber\\
&+\tfrac{1}{4}\langle H^{2}\rangle^{3}+\cD\Phi\,\langle H^{3}\cD H\rangle-\tfrac{1}{4}(\cD\Phi)^{2}\,\langle H^{4}\rangle\,,\label{L2cosm}
\end{align}
\begin{align}
\cL_{3}^{\rm cosm}={}&-\tfrac{5}{8}\langle H^{4}(\cD H)^{2}\rangle+\tfrac{5}{4}\langle H^{2}\cD H\cD^{3}H\rangle+\tfrac{1}{2}\langle H^{2}(\cD^{2}H)^{2}\rangle\nonumber\\
&+\tfrac{15}{4}\langle H(\cD H)^{2}\cD^{2}H\rangle+\tfrac{13}{16}\langle (\cD H)^{4}\rangle-\tfrac{1}{8}\langle (\cD^{3}H)^{2}\rangle\nonumber\\
&-\tfrac{3}{16}\langle H^{4}\rangle^{2}+\tfrac{1}{2}\langle H\cD^{2}H\rangle\langle H^{4}\rangle-\tfrac{3}{4}\langle H\cD^{2}H\rangle^{2}\nonumber\\
&-\tfrac{1}{8}\langle (\cD H)^{2}\rangle\langle H^{4}\rangle-\tfrac{5}{4}\langle (\cD H)^{2}\rangle\langle H\cD^{2}H\rangle-\tfrac{17}{16}\langle (\cD H)^{2}\rangle^{2}\nonumber\\
&+\tfrac{3}{4}\langle H\cD H\rangle\langle H^{3}\cD H\rangle-\tfrac{7}{2}\langle H\cD H\rangle\langle \cD H\cD^{2}H\rangle+\tfrac{11}{8}\langle H^{2}\rangle\langle H^{3}\cD^{2}H\rangle\nonumber\\
&+\tfrac{5}{8}\langle H^{2}\rangle\langle H^{2}(\cD H)^{2}\rangle-\tfrac{3}{4}\langle H^{2}\rangle\langle (\cD^{2}H)^{2}\rangle-\tfrac{19}{4}\langle H^{2}\rangle\langle H\cD H\rangle^{2}\nonumber\\
&-\tfrac{13}{16}\langle H^{2}\rangle^{2}\langle H^{4}\rangle-\tfrac{13}{8}\langle H^{2}\rangle^{2}\langle (\cD H)^{2}\rangle-\tfrac{3}{8}\langle H^{2}\rangle^{4}\nonumber\\
&+\tfrac{1}{8}\cD\Phi\,\langle H^{3}\cD^{3}H\rangle-\tfrac{9}{8}\cD\Phi\,\langle H^{2}\cD H\cD^{2}H\rangle-\tfrac{3}{2}\cD\Phi\,\langle H(\cD H)^{3}\rangle\nonumber\\
&-\tfrac{1}{2}\cD\Phi\,\langle H\cD H\rangle\langle H^{4}\rangle-\cD\Phi\,\langle H^{2}\rangle\langle H^{3}\cD H\rangle-\tfrac{1}{8}(\cD\Phi)^{2}\,\langle H^{3}\cD^{2}H\rangle\nonumber\\
&+\tfrac{3}{4}(\cD\Phi)^{2}\,\langle H^{2}(\cD H)^{2}\rangle+\tfrac{1}{4}(\cD\Phi)^{2}\,\langle H^{2}\rangle\langle H^{4}\rangle\,.\label{L3cosm}
\end{align}

\paragraph*{Lowest-order equations.} Up to a total derivative $\cL_{0}^{\rm cosm}=-(\cD\Phi)^{2}+\langle H^{2}\rangle$, and the equations of the dilaton, the scale factors and the lapse are
\begin{equation}
\cD H_{i}=\cD\Phi\,H_{i}\,,\qquad \cD^{2}\Phi=\frac12\Big[(\cD\Phi)^{2}+\langle H^{2}\rangle\Big]\,,\qquad (\cD\Phi)^{2}=\langle H^{2}\rangle\,.
\label{eomcosm}
\end{equation}
A term proportional to them, or to their derivatives, is removed by a field redefinition, at the cost of terms of higher order. Modulo such terms and total derivatives, every term with a derivative of $H_{i}$ or with more than one derivative of $\Phi$ reduces to a polynomial in $H_{i}$ and $\cD\Phi$; the even powers of $\cD\Phi$ become powers of $\langle H^{2}\rangle$, a term $\cD\Phi\,g(H)$ with $g$ homogeneous is a total derivative, and so is a multiple of $\langle H^{2}\rangle$. What remains at each order is a polynomial in $\langle H^{2k}\rangle$ with $k\geq2$. With \eqref{eomcosm}, $\cD^{2}H_{i}=2\langle H^{2}\rangle H_{i}$, so that
\begin{equation}
\cL_{1}^{\rm cosm}\to-\frac14\langle H^{4}\rangle\,,\qquad \cL_{2}^{\rm cosm}\to0\,,\qquad \cL_{3}^{\rm cosm}\to-\frac{3}{16}\langle H^{4}\rangle^{2}\,,
\label{onshell}
\end{equation}
the last one being the seventh term of \eqref{L3cosm}. The first of these is the canonical form at order $b$, and it gives $c_{2}$. At orders $b^{2}$ and $b^{3}$ the redefinitions used at the lower orders contribute, and they have to be performed explicitly.

\paragraph*{Redefinitions.} At order $b$ we take
\begin{equation}
\Phi\to\Phi-\frac{9b}{16}(\cD\Phi)^{2}\,,\qquad
\ln a_{i}\to\ln a_{i}-\frac b4\big(\cD H_{i}+\cD\Phi\,H_{i}\big)\,,\qquad
n\to n\Big[1-\frac b4\langle H^{2}\rangle-\frac{3b}{16}(\cD\Phi)^{2}\Big]\,,
\label{redef1}
\end{equation}
in the Lagrangian $n\,e^{-\Phi}\big[\cL_{0}^{\rm cosm}+b\,\cL_{1}^{\rm cosm}+b^{2}\cL_{2}^{\rm cosm}+b^{3}\cL_{3}^{\rm cosm}\big]$, with $\cD=n^{-1}\partial_{t}$ and $H_{i}=\cD\ln a_{i}$ transforming accordingly. The term of order $b$ becomes $-\frac14\langle H^{4}\rangle$ up to a total derivative. On the result we perform the redefinition of order $b^{2}$
\begin{align}
\Phi\to{}&\Phi+b^{2}\Big[\tfrac{81}{128}(\cD\Phi)^{2}\cD^{2}\Phi+\tfrac{9}{256}\langle H^{4}\rangle\Big]\,,\nonumber\\
n\to{}&n\Big\{1+b^{2}\Big[\tfrac{71}{256}\langle H^{4}\rangle+\tfrac18\langle H^{2}\rangle^{2}+\tfrac{5}{16}\langle H\cD^{2}H\rangle+\tfrac{163}{512}(\cD\Phi)^{2}\langle H^{2}\rangle-\tfrac{119}{512}\cD^{2}\Phi\,\langle H^{2}\rangle+\tfrac{45}{512}(\cD\Phi)^{4}\Big]\Big\}\,,\label{redef2}\\
\ln a_{i}\to{}&\ln a_{i}+b^{2}\Big[-\tfrac{1}{32}\cD^{3}H_{i}+\tfrac{1}{32}\cD^{3}\Phi\,H_{i}-\tfrac{1}{32}\cD^{2}\Phi\,\cD H_{i}+\tfrac{9}{32}\langle H^{2}\rangle\cD H_{i}+\tfrac18H_{i}^{2}\cD H_{i}\nonumber\\
&\qquad\qquad-\tfrac{7}{256}\cD\Phi\,\langle H^{2}\rangle H_{i}-\tfrac{23}{512}(\cD\Phi)^{3}H_{i}+\tfrac{7}{16}\langle H\cD H\rangle H_{i}-\tfrac{1}{64}\cD\Phi\,H_{i}^{3}\Big]\,,\nonumber
\end{align}
after which the term of order $b^{2}$ is a total derivative, so that $c_{3}=0$. These redefinitions are not unique; the coefficients of the canonical form do not depend on the choice.

\paragraph*{Cubic order.} After \eqref{redef1} and \eqref{redef2} the term of order $b^{3}$ can be evaluated with \eqref{eomcosm}. It receives the contribution \eqref{onshell} of $\cL_{3}^{\rm cosm}$, which is not affected by the redefinitions, and the terms generated by them from the lower orders. Those generated from $\cL_{0}^{\rm cosm}$ and from $\cL_{2}^{\rm cosm}$ vanish with \eqref{eomcosm}, and those generated from $\cL_{1}^{\rm cosm}$ give $\frac{111}{512}\langle H^{4}\rangle^{2}$. No term in $\langle H^{8}\rangle$ appears in any of them. The canonical form is therefore
\begin{equation}
n\,e^{-\Phi}\Big[-(\cD\Phi)^{2}+\langle H^{2}\rangle-\frac b4\langle H^{4}\rangle+b^{3}\Big(\frac{111}{512}-\frac{3}{16}\Big)\langle H^{4}\rangle^{2}\Big]
=n\,e^{-\Phi}\Big[-(\cD\Phi)^{2}+\langle H^{2}\rangle-\frac b4\langle H^{4}\rangle+\frac{15\,b^{3}}{512}\langle H^{4}\rangle^{2}\Big]\,,
\label{Lcanon}
\end{equation}
and with $\tr(\cD\cS)^{2k}=(-1)^{k}2^{2k+1}\langle H^{2k}\rangle$ and $b=-\ap$ it gives \eqref{cosmoresult}, in the normalization of \eqref{HZ}.

\section{Intermediate steps for the throat}
\label{sec:throatsteps}

The potentials \eqref{Vk} can be reproduced symbolically. On the static background all flat derivatives vanish. The dilaton flux has only the time component, while the other non-vanishing fluxes have all their indices along the sphere, and in every term without derivatives it is contracted with one of them. Hence only the terms without derivatives and without dilaton flux contribute: $4$ of the $14$ terms of $\cR^{(1,0)}$, $25$ of the $224$ terms of $\cR^{(2,0)}$ (appendix \ref{app:R2}) and $232$ of the $9688$ terms of $\cR^{(3,0)}$. On the round sphere, $a_{i}=a$, the fluxes are the constants \eqref{pqr}, and $F_{\ov i\ov j\ov k}$ does not appear. Every term is then a numerical coefficient times a product of powers of $p$, $q$ and $r$: by \eqref{pqr} each flux is replaced by its constant times $\epsilon_{lmn}$, with the three Kronecker deltas identifying $l,m,n$ with the flat indices of the flux in the order in which they are written, the indices are summed from $1$ to $3$, and each contracted pair of unbarred indices gives a factor $-1$, since $P_{\un a\un b}=-g_{\un a\un b}$, while a contracted pair of barred indices gives $+1$. Terms with the same number of fluxes of each type contribute to the same product of powers. Adding them we obtain $V_{0}=2r^{2}-6q^{2}$ and
\begin{align}
V_{1}={}&-6p^{4}-8p^{3}r-12p^{2}q^{2}\,,\nonumber\\
V_{2}={}&-40p^{6}-72p^{5}r-30p^{4}r^{2}-114p^{4}q^{2}-72p^{3}q^{2}r-24p^{2}q^{4}\,,\label{Vpqr}\\
V_{3}={}&-330p^{8}-792p^{7}r-604p^{6}r^{2}-144p^{5}r^{3}-1524p^{6}q^{2}-1920p^{5}q^{2}r\nonumber\\
&-540p^{4}q^{2}r^{2}-924p^{4}q^{4}-384p^{3}q^{4}r-48p^{2}q^{6}\,.\nonumber
\end{align}
With $p=(1+u)/(2\sqrt{2h}\,u^{3/2})$ and $q=(1-u)/(2\sqrt{2h}\,u^{3/2})$ these are the polynomials \eqref{Vk}. Two checks are immediate. For $q=0$, $r=-p$, \eqref{Vpqr} gives $2p^{4}$, $2p^{6}$ and $2p^{8}$, and the terms linear in $q$ are $-16p^{3}q$, $-24p^{5}q$ and $-32p^{7}q$; both agree with the expansion of the exact result \eqref{Vexact}.

The terms that contribute are listed below, grouped by their powers of $p$, $q$ and $r$. The contractions follow the convention of appendix \ref{app:gs3}: the first occurrence of an index is written down and the second up, and the indices are raised with $P$ or $\bar P$. Each entry gives the product of fluxes and, after the colon, its coefficient in the Lagrangian times the value of the contraction of the $\epsilon$ symbols, including the signs of the unbarred pairs. The coefficient of each term in \eqref{Vpqr} is the sum of the products of the two factors. On the squashed sphere the same terms contribute, with the constants replaced by the direction-dependent fluxes \eqref{twistflux}.

\medskip\noindent\textit{Terms of $\cR^{(1,0)}$.}
\paragraph*{$p^{4}$ (2 terms, sum $-6$).}\nopagebreak
\begin{flushleft}\footnotesize\setlength{\baselineskip}{14pt}
$F_{\un{c}\ov{pq}}F^{\un{c}\ov{q}}{}_{\ov{r}}F_{\un{d}}{}^{\ov{r}}{}_{\ov{s}}F^{\un{d}\ov{sp}}\colon -1\times12$;\allowbreak\ 
$F_{\un{c}\ov{pq}}F_{\un{d}}{}^{\ov{q}}{}_{\ov{r}}F^{\un{c}\ov{r}}{}_{\ov{s}}F^{\un{d}\ov{sp}}\colon 1\times6$.
\end{flushleft}
\paragraph*{$p^{3}r$ (1 term, sum $-8$).}\nopagebreak
\begin{flushleft}\footnotesize\setlength{\baselineskip}{14pt}
$F_{\un{ecd}}F^{\un{c}}{}_{\ov{pq}}F^{\un{d}\ov{q}}{}_{\ov{r}}F^{\un{e}\ov{rp}}\colon \tfrac{4}{3}\times(-6)$.
\end{flushleft}
\paragraph*{$p^{2}q^{2}$ (1 term, sum $-12$).}\nopagebreak
\begin{flushleft}\footnotesize\setlength{\baselineskip}{14pt}
$F_{\un{e}\ov{c}\un{c}}F^{\un{e}\ov{c}}{}_{\un{d}}F^{\un{c}}{}_{\ov{pq}}F^{\un{d}\ov{qp}}\colon -1\times12$.
\end{flushleft}

\medskip\noindent\textit{Terms of $\cR^{(2,0)}$.}
\paragraph*{$p^{6}$ (7 terms, sum $-40$).}\nopagebreak
\begin{flushleft}\footnotesize\setlength{\baselineskip}{14pt}
$F_{\un{a}\ov{ab}}F_{\un{b}}{}^{\ov{b}}{}_{\ov{c}}F_{\un{c}}{}^{\ov{ca}}F^{\un{a}}{}_{\ov{de}}F^{\un{b}\ov{e}}{}_{\ov{f}}F^{\un{c}\ov{fd}}\colon \tfrac{2}{3}\times(-6)$;\allowbreak\ 
$F_{\un{a}\ov{ab}}F^{\un{a}\ov{b}}{}_{\ov{c}}F_{\un{b}}{}^{\ov{c}}{}_{\ov{d}}F_{\un{c}}{}^{\ov{da}}F^{\un{b}}{}_{\ov{ef}}F^{\un{c}\ov{fe}}\colon -1\times24$;\allowbreak\ 
$F_{\un{a}\ov{ab}}F_{\un{b}}{}^{\ov{b}}{}_{\ov{c}}F^{\un{a}\ov{c}}{}_{\ov{d}}F_{\un{c}}{}^{\ov{d}}{}_{\ov{e}}F^{\un{b}\ov{e}}{}_{\ov{f}}F^{\un{c}\ov{fa}}\colon -4\times6$;\allowbreak\ 
$F_{\un{a}\ov{ab}}F_{\un{b}}{}^{\ov{b}}{}_{\ov{c}}F^{\un{a}\ov{c}}{}_{\ov{d}}F^{\un{b}\ov{d}}{}_{\ov{e}}F_{\un{c}}{}^{\ov{e}}{}_{\ov{f}}F^{\un{c}\ov{fa}}\colon 8\times12$;\allowbreak\ 
$F_{\un{a}\ov{ab}}F_{\un{b}}{}^{\ov{b}}{}_{\ov{c}}F_{\un{c}}{}^{\ov{c}}{}_{\ov{d}}F^{\un{c}\ov{d}}{}_{\ov{e}}F^{\un{b}\ov{e}}{}_{\ov{f}}F^{\un{a}\ov{fa}}\colon -2\times24$;\allowbreak\ 
$F_{\un{a}\ov{ab}}F_{\un{b}}{}^{\ov{b}}{}_{\ov{c}}F^{\un{b}\ov{c}}{}_{\ov{d}}F_{\un{c}}{}^{\ov{d}}{}_{\ov{e}}F^{\un{c}\ov{e}}{}_{\ov{f}}F^{\un{a}\ov{fa}}\colon -2\times24$;\allowbreak\ 
$F_{\un{a}\ov{ab}}F_{\un{b}}{}^{\ov{b}}{}_{\ov{c}}F^{\un{a}\ov{c}}{}_{\ov{d}}F_{\un{c}}{}^{\ov{da}}F^{\un{b}}{}_{\ov{ef}}F^{\un{c}\ov{fe}}\colon 1\times12$.
\end{flushleft}
\paragraph*{$p^{5}r$ (3 terms, sum $-72$).}\nopagebreak
\begin{flushleft}\footnotesize\setlength{\baselineskip}{14pt}
$F_{\un{abc}}F^{\un{b}}{}_{\ov{ab}}F_{\un{d}}{}^{\ov{b}}{}_{\ov{c}}F^{\un{a}\ov{ca}}F^{\un{c}}{}_{\ov{de}}F^{\un{d}\ov{ed}}\colon 2\times(-12)$;\allowbreak\ 
$F_{\un{abc}}F^{\un{b}}{}_{\ov{ab}}F_{\un{d}}{}^{\ov{b}}{}_{\ov{c}}F^{\un{c}\ov{c}}{}_{\ov{d}}F^{\un{d}\ov{d}}{}_{\ov{e}}F^{\un{a}\ov{ea}}\colon -8\times(-6)$;\allowbreak\ 
$F_{\un{abc}}F^{\un{b}}{}_{\ov{ab}}F_{\un{d}}{}^{\ov{b}}{}_{\ov{c}}F^{\un{d}\ov{c}}{}_{\ov{d}}F^{\un{a}\ov{d}}{}_{\ov{e}}F^{\un{c}\ov{ea}}\colon -8\times12$.
\end{flushleft}
\paragraph*{$p^{4}r^{2}$ (2 terms, sum $-30$).}\nopagebreak
\begin{flushleft}\footnotesize\setlength{\baselineskip}{14pt}
$F_{\un{abc}}F^{\un{a}}{}_{\un{de}}F^{\un{b}}{}_{\ov{ab}}F^{\un{d}\ov{ba}}F^{\un{c}}{}_{\ov{cd}}F^{\un{e}\ov{dc}}\colon \tfrac{1}{4}\times(-24)$;\allowbreak\ 
$F_{\un{abc}}F^{\un{b}}{}_{\un{de}}F^{\un{d}}{}_{\ov{ab}}F^{\un{a}\ov{b}}{}_{\ov{c}}F^{\un{c}\ov{c}}{}_{\ov{d}}F^{\un{e}\ov{da}}\colon -4\times6$.
\end{flushleft}
\paragraph*{$p^{4}q^{2}$ (9 terms, sum $-114$).}\nopagebreak
\begin{flushleft}\footnotesize\setlength{\baselineskip}{14pt}
$F_{\un{a}\ov{a}\un{b}}F_{\un{c}}{}^{\ov{a}}{}_{\un{d}}F^{\un{b}}{}_{\ov{bc}}F^{\un{d}\ov{cb}}F^{\un{a}}{}_{\ov{de}}F^{\un{c}\ov{ed}}\colon -\tfrac{1}{4}\times24$;\allowbreak\ 
$F_{\un{a}\ov{a}\un{b}}F^{\un{a}\ov{a}}{}_{\un{c}}F^{\un{b}}{}_{\ov{bc}}F_{\un{d}}{}^{\ov{cb}}F^{\un{c}}{}_{\ov{de}}F^{\un{d}\ov{ed}}\colon -\tfrac{1}{2}\times24$;\allowbreak\ 
$F_{\un{a}\ov{a}\un{b}}F^{\un{a}\ov{a}}{}_{\un{c}}F^{\un{b}}{}_{\ov{bc}}F_{\un{d}}{}^{\ov{c}}{}_{\ov{d}}F^{\un{c}\ov{d}}{}_{\ov{e}}F^{\un{d}\ov{eb}}\colon 4\times12$;\allowbreak\ 
$F_{\un{a}\ov{a}\un{b}}F^{\un{a}\ov{a}}{}_{\un{c}}F^{\un{b}}{}_{\ov{bc}}F_{\un{d}}{}^{\ov{c}}{}_{\ov{d}}F^{\un{d}\ov{d}}{}_{\ov{e}}F^{\un{c}\ov{eb}}\colon -4\times24$;\allowbreak\ 
$F_{\un{a}\ov{ab}}F^{\un{a}\ov{b}}{}_{\ov{c}}F_{\un{b}}{}^{\ov{c}}{}_{\un{c}}F^{\un{b}\ov{a}}{}_{\un{d}}F^{\un{c}}{}_{\ov{de}}F^{\un{d}\ov{ed}}\colon -1\times24$;\allowbreak\ 
$F_{\un{a}\ov{ab}}F^{\un{a}\ov{b}}{}_{\un{b}}F_{\un{c}\ov{c}\un{d}}F^{\un{c}\ov{ca}}F^{\un{b}}{}_{\ov{de}}F^{\un{d}\ov{ed}}\colon -1\times24$;\allowbreak\ 
$F_{\un{a}\ov{ab}}F^{\un{a}\ov{b}}{}_{\un{b}}F_{\un{c}}{}^{\ov{a}}{}_{\un{d}}F^{\un{b}}{}_{\ov{cd}}F^{\un{d}\ov{d}}{}_{\ov{e}}F^{\un{c}\ov{ec}}\colon 4\times(-12)$;\allowbreak\ 
$F_{\un{a}\ov{ab}}F_{\un{b}}{}^{\ov{b}}{}_{\ov{c}}F^{\un{a}\ov{c}}{}_{\un{c}}F^{\un{b}\ov{a}}{}_{\un{d}}F^{\un{c}}{}_{\ov{de}}F^{\un{d}\ov{ed}}\colon 2\times12$;\allowbreak\ 
$F_{\un{a}\ov{ab}}F_{\un{b}}{}^{\ov{b}}{}_{\un{c}}F^{\un{b}\ov{a}}{}_{\un{d}}F^{\un{c}}{}_{\ov{cd}}F^{\un{d}\ov{d}}{}_{\ov{e}}F^{\un{a}\ov{ec}}\colon -4\times(-6)$.
\end{flushleft}
\paragraph*{$p^{3}q^{2}r$ (3 terms, sum $-72$).}\nopagebreak
\begin{flushleft}\footnotesize\setlength{\baselineskip}{14pt}
$F_{\un{a}\ov{a}\un{b}}F^{\un{a}\ov{a}}{}_{\un{c}}F^{\un{b}}{}_{\un{de}}F^{\un{d}}{}_{\ov{bc}}F^{\un{c}\ov{c}}{}_{\ov{d}}F^{\un{e}\ov{db}}\colon -2\times12$;\allowbreak\ 
$F_{\un{abc}}F^{\un{b}}{}_{\ov{ab}}F^{\un{c}\ov{b}}{}_{\un{d}}F^{\un{a}\ov{a}}{}_{\un{e}}F^{\un{d}}{}_{\ov{cd}}F^{\un{e}\ov{dc}}\colon 2\times(-12)$;\allowbreak\ 
$F_{\un{abc}}F^{\un{b}}{}_{\ov{a}\un{d}}F^{\un{a}\ov{a}}{}_{\un{e}}F^{\un{d}}{}_{\ov{bc}}F^{\un{e}\ov{c}}{}_{\ov{d}}F^{\un{c}\ov{db}}\colon -4\times6$.
\end{flushleft}
\paragraph*{$p^{2}q^{4}$ (1 term, sum $-24$).}\nopagebreak
\begin{flushleft}\footnotesize\setlength{\baselineskip}{14pt}
$F_{\un{a}\ov{a}\un{b}}F^{\un{a}\ov{a}}{}_{\un{c}}F^{\un{b}}{}_{\ov{b}\un{d}}F^{\un{c}\ov{b}}{}_{\un{e}}F^{\un{d}}{}_{\ov{cd}}F^{\un{e}\ov{dc}}\colon -1\times24$.
\end{flushleft}

\medskip\noindent\textit{Terms of $\cR^{(3,0)}$.}
\paragraph*{$p^{8}$ (29 terms, sum $-330$).}\nopagebreak
\begin{flushleft}\footnotesize\setlength{\baselineskip}{14pt}
$F_{\un{a}\ov{ab}}F_{\un{b}}{}^{\ov{b}}{}_{\ov{c}}F_{\un{c}}{}^{\ov{c}}{}_{\ov{d}}F_{\un{d}}{}^{\ov{da}}F^{\un{a}}{}_{\ov{ef}}F^{\un{b}\ov{fe}}F^{\un{c}}{}_{\ov{gh}}F^{\un{d}\ov{hg}}\colon -\tfrac{1}{4}\times48$;\allowbreak\ 
$F_{\un{a}\ov{ab}}F_{\un{b}}{}^{\ov{b}}{}_{\ov{c}}F^{\un{a}\ov{c}}{}_{\ov{d}}F_{\un{c}}{}^{\ov{d}}{}_{\ov{e}}F_{\un{d}}{}^{\ov{ea}}F^{\un{d}}{}_{\ov{fg}}F^{\un{c}\ov{g}}{}_{\ov{h}}F^{\un{b}\ov{hf}}\colon 8\times6$;\allowbreak\ 
$F_{\un{a}\ov{ab}}F_{\un{b}}{}^{\ov{b}}{}_{\ov{c}}F_{\un{c}}{}^{\ov{c}}{}_{\ov{d}}F_{\un{d}}{}^{\ov{d}}{}_{\ov{e}}F^{\un{a}\ov{ea}}F^{\un{c}}{}_{\ov{fg}}F^{\un{d}\ov{g}}{}_{\ov{h}}F^{\un{b}\ov{hf}}\colon 8\times(-12)$;\allowbreak\ 
$F_{\un{a}\ov{ab}}F_{\un{b}}{}^{\ov{b}}{}_{\ov{c}}F^{\un{a}\ov{c}}{}_{\ov{d}}F_{\un{c}}{}^{\ov{da}}F_{\un{d}\ov{ef}}F^{\un{c}\ov{f}}{}_{\ov{g}}F^{\un{d}\ov{g}}{}_{\ov{h}}F^{\un{b}\ov{he}}\colon -3\times12$;\allowbreak\ 
$F_{\un{a}\ov{ab}}F_{\un{b}}{}^{\ov{b}}{}_{\ov{c}}F^{\un{a}\ov{c}}{}_{\ov{d}}F_{\un{c}}{}^{\ov{da}}F_{\un{d}\ov{ef}}F^{\un{c}\ov{f}}{}_{\ov{g}}F^{\un{b}\ov{g}}{}_{\ov{h}}F^{\un{d}\ov{he}}\colon 6\times24$;\allowbreak\ 
$F_{\un{a}\ov{ab}}F_{\un{b}}{}^{\ov{b}}{}_{\ov{c}}F_{\un{c}}{}^{\ov{c}}{}_{\ov{d}}F^{\un{a}\ov{da}}F_{\un{d}\ov{ef}}F^{\un{c}\ov{f}}{}_{\ov{g}}F^{\un{b}\ov{g}}{}_{\ov{h}}F^{\un{d}\ov{he}}\colon -3\times48$;\allowbreak\ 
$F_{\un{a}\ov{ab}}F_{\un{b}}{}^{\ov{b}}{}_{\ov{c}}F_{\un{c}}{}^{\ov{c}}{}_{\ov{d}}F_{\un{d}}{}^{\ov{da}}F^{\un{a}}{}_{\ov{ef}}F^{\un{c}\ov{fe}}F^{\un{b}}{}_{\ov{gh}}F^{\un{d}\ov{hg}}\colon \tfrac{1}{4}\times24$;\allowbreak\ 
$F_{\un{a}\ov{ab}}F_{\un{b}}{}^{\ov{b}}{}_{\ov{c}}F_{\un{c}}{}^{\ov{ca}}F^{\un{a}}{}_{\ov{de}}F^{\un{b}\ov{e}}{}_{\ov{f}}F_{\un{d}}{}^{\ov{fd}}F^{\un{c}}{}_{\ov{gh}}F^{\un{d}\ov{hg}}\colon 1\times(-12)$;\allowbreak\ 
$F_{\un{a}\ov{ab}}F^{\un{a}\ov{b}}{}_{\ov{c}}F_{\un{b}}{}^{\ov{c}}{}_{\ov{d}}F_{\un{c}}{}^{\ov{da}}F^{\un{b}}{}_{\ov{ef}}F_{\un{d}}{}^{\ov{fe}}F^{\un{c}}{}_{\ov{gh}}F^{\un{d}\ov{hg}}\colon -\tfrac{1}{2}\times48$;\allowbreak\ 
$F_{\un{a}\ov{ab}}F_{\un{b}}{}^{\ov{b}}{}_{\ov{c}}F^{\un{a}\ov{c}}{}_{\ov{d}}F_{\un{c}}{}^{\ov{d}}{}_{\ov{e}}F^{\un{b}\ov{e}}{}_{\ov{f}}F_{\un{d}}{}^{\ov{fa}}F^{\un{c}}{}_{\ov{gh}}F^{\un{d}\ov{hg}}\colon -4\times12$;\allowbreak\ 
$F_{\un{a}\ov{ab}}F_{\un{b}}{}^{\ov{b}}{}_{\ov{c}}F^{\un{a}\ov{c}}{}_{\ov{d}}F_{\un{c}}{}^{\ov{d}}{}_{\ov{e}}F_{\un{d}}{}^{\ov{e}}{}_{\ov{f}}F^{\un{c}\ov{fa}}F^{\un{b}}{}_{\ov{gh}}F^{\un{d}\ov{hg}}\colon -2\times12$;\allowbreak\ 
$F_{\un{a}\ov{ab}}F_{\un{b}}{}^{\ov{b}}{}_{\ov{c}}F_{\un{c}}{}^{\ov{c}}{}_{\ov{d}}F_{\un{d}}{}^{\ov{d}}{}_{\ov{e}}F^{\un{d}\ov{e}}{}_{\ov{f}}F^{\un{b}\ov{f}}{}_{\ov{g}}F^{\un{c}\ov{g}}{}_{\ov{h}}F^{\un{a}\ov{ha}}\colon 8\times24$;\allowbreak\ 
$F_{\un{a}\ov{ab}}F_{\un{b}}{}^{\ov{b}}{}_{\ov{c}}F_{\un{c}}{}^{\ov{c}}{}_{\ov{d}}F_{\un{d}}{}^{\ov{d}}{}_{\ov{e}}F^{\un{b}\ov{e}}{}_{\ov{f}}F^{\un{d}\ov{f}}{}_{\ov{g}}F^{\un{c}\ov{g}}{}_{\ov{h}}F^{\un{a}\ov{ha}}\colon -32\times12$;\allowbreak\ 
$F_{\un{a}\ov{ab}}F_{\un{b}}{}^{\ov{b}}{}_{\ov{c}}F_{\un{c}}{}^{\ov{c}}{}_{\ov{d}}F_{\un{d}}{}^{\ov{d}}{}_{\ov{e}}F^{\un{c}\ov{e}}{}_{\ov{f}}F^{\un{d}\ov{f}}{}_{\ov{g}}F^{\un{b}\ov{g}}{}_{\ov{h}}F^{\un{a}\ov{ha}}\colon 16\times24$;\allowbreak\ 
$F_{\un{a}\ov{ab}}F_{\un{b}}{}^{\ov{b}}{}_{\ov{c}}F_{\un{c}}{}^{\ov{c}}{}_{\ov{d}}F^{\un{c}\ov{d}}{}_{\ov{e}}F^{\un{b}\ov{e}}{}_{\ov{f}}F_{\un{d}}{}^{\ov{f}}{}_{\ov{g}}F^{\un{d}\ov{g}}{}_{\ov{h}}F^{\un{a}\ov{ha}}\colon -14\times48$;\allowbreak\ 
$F_{\un{a}\ov{ab}}F_{\un{b}}{}^{\ov{b}}{}_{\ov{c}}F_{\un{c}}{}^{\ov{c}}{}_{\ov{d}}F^{\un{c}\ov{d}}{}_{\ov{e}}F_{\un{d}}{}^{\ov{e}}{}_{\ov{f}}F^{\un{b}\ov{f}}{}_{\ov{g}}F^{\un{d}\ov{g}}{}_{\ov{h}}F^{\un{a}\ov{ha}}\colon 20\times24$;\allowbreak\ 
$F_{\un{a}\ov{ab}}F_{\un{b}}{}^{\ov{b}}{}_{\ov{c}}F_{\un{c}}{}^{\ov{c}}{}_{\ov{d}}F^{\un{b}\ov{d}}{}_{\ov{e}}F_{\un{d}}{}^{\ov{e}}{}_{\ov{f}}F^{\un{c}\ov{f}}{}_{\ov{g}}F^{\un{d}\ov{g}}{}_{\ov{h}}F^{\un{a}\ov{ha}}\colon -24\times12$;\allowbreak\ 
$F_{\un{a}\ov{ab}}F_{\un{b}}{}^{\ov{b}}{}_{\ov{c}}F_{\un{c}}{}^{\ov{c}}{}_{\ov{d}}F^{\un{a}\ov{d}}{}_{\ov{e}}F^{\un{c}\ov{e}}{}_{\ov{f}}F_{\un{d}}{}^{\ov{f}}{}_{\ov{g}}F^{\un{b}\ov{g}}{}_{\ov{h}}F^{\un{d}\ov{ha}}\colon 16\times6$;\allowbreak\ 
$F_{\un{a}\ov{ab}}F_{\un{b}}{}^{\ov{b}}{}_{\ov{c}}F^{\un{a}\ov{c}}{}_{\ov{d}}F_{\un{c}}{}^{\ov{d}}{}_{\ov{e}}F_{\un{d}}{}^{\ov{e}}{}_{\ov{f}}F^{\un{b}\ov{f}}{}_{\ov{g}}F^{\un{d}\ov{g}}{}_{\ov{h}}F^{\un{c}\ov{ha}}\colon 8\times6$;\allowbreak\ 
$F_{\un{a}\ov{ab}}F_{\un{b}}{}^{\ov{b}}{}_{\ov{c}}F^{\un{a}\ov{c}}{}_{\ov{d}}F^{\un{b}\ov{d}}{}_{\ov{e}}F_{\un{c}}{}^{\ov{e}}{}_{\ov{f}}F_{\un{d}}{}^{\ov{f}}{}_{\ov{g}}F^{\un{c}\ov{g}}{}_{\ov{h}}F^{\un{d}\ov{ha}}\colon -16\times12$;\allowbreak\ 
$F_{\un{a}\ov{ab}}F_{\un{b}}{}^{\ov{b}}{}_{\ov{c}}F_{\un{c}}{}^{\ov{c}}{}_{\ov{d}}F_{\un{d}}{}^{\ov{d}}{}_{\ov{e}}F^{\un{d}\ov{e}}{}_{\ov{f}}F^{\un{c}\ov{f}}{}_{\ov{g}}F^{\un{b}\ov{g}}{}_{\ov{h}}F^{\un{a}\ov{ha}}\colon -4\times48$;\allowbreak\ 
$F_{\un{a}\ov{ab}}F_{\un{b}}{}^{\ov{b}}{}_{\ov{c}}F^{\un{a}\ov{c}}{}_{\ov{d}}F^{\un{b}\ov{d}}{}_{\ov{e}}F_{\un{c}}{}^{\ov{e}}{}_{\ov{f}}F_{\un{d}}{}^{\ov{fa}}F^{\un{c}}{}_{\ov{gh}}F^{\un{d}\ov{hg}}\colon 4\times24$;\allowbreak\ 
$F_{\un{a}\ov{ab}}F_{\un{b}}{}^{\ov{b}}{}_{\ov{c}}F^{\un{a}\ov{c}}{}_{\ov{d}}F_{\un{c}}{}^{\ov{d}}{}_{\ov{e}}F_{\un{d}}{}^{\ov{e}}{}_{\ov{f}}F^{\un{d}\ov{fa}}F^{\un{b}}{}_{\ov{gh}}F^{\un{c}\ov{hg}}\colon 8\times24$;\allowbreak\ 
$F_{\un{a}\ov{ab}}F_{\un{b}}{}^{\ov{b}}{}_{\ov{c}}F^{\un{a}\ov{c}}{}_{\ov{d}}F^{\un{b}\ov{d}}{}_{\ov{e}}F_{\un{c}}{}^{\ov{e}}{}_{\ov{f}}F^{\un{c}\ov{f}}{}_{\ov{g}}F_{\un{d}}{}^{\ov{g}}{}_{\ov{h}}F^{\un{d}\ov{ha}}\colon 28\times24$;\allowbreak\ 
$F_{\un{a}\ov{ab}}F_{\un{b}}{}^{\ov{b}}{}_{\ov{c}}F_{\un{c}}{}^{\ov{c}}{}_{\ov{d}}F^{\un{c}\ov{d}}{}_{\ov{e}}F^{\un{b}\ov{e}}{}_{\ov{f}}F_{\un{d}}{}^{\ov{fa}}F^{\un{a}}{}_{\ov{gh}}F^{\un{d}\ov{hg}}\colon -2\times48$;\allowbreak\ 
$F_{\un{a}\ov{ab}}F_{\un{b}}{}^{\ov{b}}{}_{\ov{c}}F_{\un{c}}{}^{\ov{c}}{}_{\ov{d}}F^{\un{c}\ov{d}}{}_{\ov{e}}F_{\un{d}}{}^{\ov{e}}{}_{\ov{f}}F^{\un{a}\ov{fa}}F^{\un{b}}{}_{\ov{gh}}F^{\un{d}\ov{hg}}\colon -1\times48$;\allowbreak\ 
$F_{\un{a}\ov{ab}}F_{\un{b}}{}^{\ov{b}}{}_{\ov{c}}F^{\un{b}\ov{c}}{}_{\ov{d}}F_{\un{c}}{}^{\ov{d}}{}_{\ov{e}}F^{\un{c}\ov{e}}{}_{\ov{f}}F_{\un{d}}{}^{\ov{fa}}F^{\un{a}}{}_{\ov{gh}}F^{\un{d}\ov{hg}}\colon -3\times48$;\allowbreak\ 
$F_{\un{a}\ov{ab}}F^{\un{a}\ov{b}}{}_{\ov{c}}F_{\un{b}}{}^{\ov{c}}{}_{\ov{d}}F^{\un{b}\ov{d}}{}_{\ov{e}}F_{\un{c}}{}^{\ov{e}}{}_{\ov{f}}F^{\un{c}\ov{f}}{}_{\ov{g}}F_{\un{d}}{}^{\ov{g}}{}_{\ov{h}}F^{\un{d}\ov{ha}}\colon -6\times48$;\allowbreak\ 
$F_{\un{a}\ov{ab}}F_{\un{b}}{}^{\ov{b}}{}_{\ov{c}}F^{\un{a}\ov{c}}{}_{\ov{d}}F_{\un{c}}{}^{\ov{da}}F^{\un{b}}{}_{\ov{ef}}F_{\un{d}}{}^{\ov{fe}}F^{\un{c}}{}_{\ov{gh}}F^{\un{d}\ov{hg}}\colon \tfrac{1}{2}\times24$.
\end{flushleft}
\paragraph*{$p^{7}r$ (21 terms, sum $-792$).}\nopagebreak
\begin{flushleft}\footnotesize\setlength{\baselineskip}{14pt}
$F_{\un{abc}}F^{\un{b}}{}_{\ov{ab}}F_{\un{d}}{}^{\ov{b}}{}_{\ov{c}}F^{\un{a}\ov{ca}}F^{\un{c}}{}_{\ov{de}}F_{\un{e}}{}^{\ov{ed}}F^{\un{d}}{}_{\ov{fg}}F^{\un{e}\ov{gf}}\colon 1\times(-24)$;\allowbreak\ 
$F_{\un{abc}}F^{\un{b}}{}_{\ov{ab}}F_{\un{d}}{}^{\ov{ba}}F^{\un{c}}{}_{\ov{cd}}F_{\un{e}}{}^{\ov{dc}}F^{\un{a}}{}_{\ov{ef}}F^{\un{d}\ov{f}}{}_{\ov{g}}F^{\un{e}\ov{ge}}\colon 1\times(-24)$;\allowbreak\ 
$F_{\un{abc}}F^{\un{b}}{}_{\ov{ab}}F_{\un{d}}{}^{\ov{b}}{}_{\ov{c}}F_{\un{e}}{}^{\ov{c}}{}_{\ov{d}}F^{\un{c}\ov{da}}F^{\un{a}}{}_{\ov{ef}}F^{\un{e}\ov{f}}{}_{\ov{g}}F^{\un{d}\ov{ge}}\colon -8\times6$;\allowbreak\ 
$F_{\un{abc}}F_{\un{d}\ov{ab}}F^{\un{c}\ov{b}}{}_{\ov{c}}F^{\un{d}\ov{c}}{}_{\ov{d}}F^{\un{b}\ov{d}}{}_{\ov{e}}F_{\un{e}}{}^{\ov{ea}}F^{\un{e}}{}_{\ov{fg}}F^{\un{a}\ov{gf}}\colon 8\times12$;\allowbreak\ 
$F_{\un{abc}}F_{\un{d}\ov{ab}}F^{\un{c}\ov{b}}{}_{\ov{c}}F_{\un{e}}{}^{\ov{c}}{}_{\ov{d}}F^{\un{b}\ov{d}}{}_{\ov{e}}F^{\un{d}\ov{ea}}F^{\un{e}}{}_{\ov{fg}}F^{\un{a}\ov{gf}}\colon 4\times(-24)$;\allowbreak\ 
$F_{\un{abc}}F_{\un{d}\ov{ab}}F^{\un{c}\ov{b}}{}_{\ov{c}}F^{\un{b}\ov{c}}{}_{\ov{d}}F_{\un{e}}{}^{\ov{d}}{}_{\ov{e}}F^{\un{d}\ov{ea}}F^{\un{e}}{}_{\ov{fg}}F^{\un{a}\ov{gf}}\colon -8\times24$;\allowbreak\ 
$F_{\un{abc}}F_{\un{d}\ov{ab}}F^{\un{c}\ov{b}}{}_{\ov{c}}F^{\un{d}\ov{c}}{}_{\ov{d}}F_{\un{e}}{}^{\ov{da}}F^{\un{a}}{}_{\ov{ef}}F^{\un{e}\ov{f}}{}_{\ov{g}}F^{\un{b}\ov{ge}}\colon 10\times12$;\allowbreak\ 
$F_{\un{abc}}F_{\un{d}\ov{ab}}F^{\un{c}\ov{b}}{}_{\ov{c}}F_{\un{e}}{}^{\ov{c}}{}_{\ov{d}}F^{\un{d}\ov{da}}F^{\un{a}}{}_{\ov{ef}}F^{\un{e}\ov{f}}{}_{\ov{g}}F^{\un{b}\ov{ge}}\colon -10\times24$;\allowbreak\ 
$F_{\un{abc}}F_{\un{d}\ov{ab}}F^{\un{c}\ov{b}}{}_{\ov{c}}F^{\un{a}\ov{c}}{}_{\ov{d}}F^{\un{d}\ov{d}}{}_{\ov{e}}F_{\un{e}}{}^{\ov{ea}}F^{\un{e}}{}_{\ov{fg}}F^{\un{b}\ov{gf}}\colon -4\times(-12)$;\allowbreak\ 
$F_{\un{abc}}F^{\un{b}}{}_{\ov{ab}}F_{\un{d}}{}^{\ov{b}}{}_{\ov{c}}F^{\un{c}\ov{c}}{}_{\ov{d}}F_{\un{e}}{}^{\ov{d}}{}_{\ov{e}}F^{\un{a}\ov{ea}}F^{\un{d}}{}_{\ov{fg}}F^{\un{e}\ov{gf}}\colon -4\times(-12)$;\allowbreak\ 
$F_{\un{abc}}F^{\un{b}}{}_{\ov{ab}}F_{\un{d}}{}^{\ov{b}}{}_{\ov{c}}F_{\un{e}}{}^{\ov{c}}{}_{\ov{d}}F^{\un{e}\ov{d}}{}_{\ov{e}}F^{\un{d}\ov{e}}{}_{\ov{f}}F^{\un{a}\ov{f}}{}_{\ov{g}}F^{\un{c}\ov{ga}}\colon -16\times24$;\allowbreak\ 
$F_{\un{abc}}F^{\un{b}}{}_{\ov{ab}}F_{\un{d}}{}^{\ov{b}}{}_{\ov{c}}F_{\un{e}}{}^{\ov{c}}{}_{\ov{d}}F^{\un{e}\ov{d}}{}_{\ov{e}}F^{\un{a}\ov{e}}{}_{\ov{f}}F^{\un{d}\ov{f}}{}_{\ov{g}}F^{\un{c}\ov{ga}}\colon 32\times12$;\allowbreak\ 
$F_{\un{abc}}F^{\un{b}}{}_{\ov{ab}}F_{\un{d}}{}^{\ov{b}}{}_{\ov{c}}F_{\un{e}}{}^{\ov{c}}{}_{\ov{d}}F^{\un{d}\ov{d}}{}_{\ov{e}}F^{\un{a}\ov{e}}{}_{\ov{f}}F^{\un{e}\ov{f}}{}_{\ov{g}}F^{\un{c}\ov{ga}}\colon -32\times6$;\allowbreak\ 
$F_{\un{abc}}F^{\un{b}}{}_{\ov{ab}}F_{\un{d}}{}^{\ov{b}}{}_{\ov{c}}F_{\un{e}}{}^{\ov{c}}{}_{\ov{d}}F^{\un{c}\ov{d}}{}_{\ov{e}}F^{\un{e}\ov{e}}{}_{\ov{f}}F^{\un{d}\ov{f}}{}_{\ov{g}}F^{\un{a}\ov{ga}}\colon 16\times(-6)$;\allowbreak\ 
$F_{\un{abc}}F^{\un{b}}{}_{\ov{ab}}F_{\un{d}}{}^{\ov{b}}{}_{\ov{c}}F_{\un{e}}{}^{\ov{c}}{}_{\ov{d}}F^{\un{c}\ov{d}}{}_{\ov{e}}F^{\un{e}\ov{e}}{}_{\ov{f}}F^{\un{a}\ov{f}}{}_{\ov{g}}F^{\un{d}\ov{ga}}\colon 16\times(-6)$;\allowbreak\ 
$F_{\un{abc}}F^{\un{b}}{}_{\ov{ab}}F_{\un{d}}{}^{\ov{b}}{}_{\ov{c}}F^{\un{c}\ov{c}}{}_{\ov{d}}F^{\un{d}\ov{d}}{}_{\ov{e}}F^{\un{a}\ov{e}}{}_{\ov{f}}F_{\un{e}}{}^{\ov{f}}{}_{\ov{g}}F^{\un{e}\ov{ga}}\colon -16\times(-12)$;\allowbreak\ 
$F_{\un{abc}}F^{\un{b}}{}_{\ov{ab}}F^{\un{a}\ov{b}}{}_{\ov{c}}F_{\un{d}}{}^{\ov{c}}{}_{\ov{d}}F_{\un{e}}{}^{\ov{d}}{}_{\ov{e}}F^{\un{d}\ov{e}}{}_{\ov{f}}F^{\un{e}\ov{f}}{}_{\ov{g}}F^{\un{c}\ov{ga}}\colon 32\times12$;\allowbreak\ 
$F_{\un{abc}}F^{\un{b}}{}_{\ov{ab}}F^{\un{a}\ov{b}}{}_{\ov{c}}F_{\un{d}}{}^{\ov{c}}{}_{\ov{d}}F^{\un{c}\ov{d}}{}_{\ov{e}}F^{\un{d}\ov{e}}{}_{\ov{f}}F_{\un{e}}{}^{\ov{f}}{}_{\ov{g}}F^{\un{e}\ov{ga}}\colon 48\times12$;\allowbreak\ 
$F_{\un{abc}}F^{\un{b}}{}_{\ov{ab}}F_{\un{d}}{}^{\ov{b}}{}_{\ov{c}}F_{\un{e}}{}^{\ov{c}}{}_{\ov{d}}F^{\un{a}\ov{d}}{}_{\ov{e}}F^{\un{c}\ov{ea}}F^{\un{d}}{}_{\ov{fg}}F^{\un{e}\ov{gf}}\colon -4\times24$;\allowbreak\ 
$F_{\un{abc}}F^{\un{b}}{}_{\ov{ab}}F_{\un{d}}{}^{\ov{b}}{}_{\ov{c}}F^{\un{d}\ov{c}}{}_{\ov{d}}F^{\un{c}\ov{d}}{}_{\ov{e}}F^{\un{a}\ov{e}}{}_{\ov{f}}F_{\un{e}}{}^{\ov{f}}{}_{\ov{g}}F^{\un{e}\ov{ga}}\colon 20\times(-24)$;\allowbreak\ 
$F_{\un{abc}}F^{\un{b}}{}_{\ov{ab}}F^{\un{c}\ov{b}}{}_{\ov{c}}F^{\un{a}\ov{c}}{}_{\ov{d}}F_{\un{d}}{}^{\ov{d}}{}_{\ov{e}}F^{\un{d}\ov{e}}{}_{\ov{f}}F_{\un{e}}{}^{\ov{f}}{}_{\ov{g}}F^{\un{e}\ov{ga}}\colon 28\times(-24)$.
\end{flushleft}
\paragraph*{$p^{6}r^{2}$ (15 terms, sum $-604$).}\nopagebreak
\begin{flushleft}\footnotesize\setlength{\baselineskip}{14pt}
$F_{\un{abc}}F_{\un{def}}F^{\un{b}}{}_{\ov{ab}}F^{\un{e}\ov{ba}}F^{\un{c}}{}_{\ov{cd}}F^{\un{f}\ov{dc}}F^{\un{a}}{}_{\ov{ef}}F^{\un{d}\ov{fe}}\colon \tfrac{1}{12}\times(-48)$;\allowbreak\ 
$F_{\un{abc}}F_{\un{def}}F^{\un{b}}{}_{\ov{ab}}F^{\un{f}\ov{b}}{}_{\ov{c}}F^{\un{e}\ov{c}}{}_{\ov{d}}F^{\un{c}\ov{da}}F^{\un{a}}{}_{\ov{ef}}F^{\un{d}\ov{fe}}\colon -2\times12$;\allowbreak\ 
$F_{\un{abc}}F^{\un{a}}{}_{\un{de}}F^{\un{b}}{}_{\ov{ab}}F^{\un{e}\ov{b}}{}_{\ov{c}}F_{\un{f}}{}^{\ov{c}}{}_{\ov{d}}F^{\un{c}\ov{da}}F^{\un{f}}{}_{\ov{ef}}F^{\un{d}\ov{fe}}\colon -8\times12$;\allowbreak\ 
$F_{\un{abc}}F^{\un{a}}{}_{\un{de}}F^{\un{b}}{}_{\ov{ab}}F^{\un{e}\ov{b}}{}_{\ov{c}}F_{\un{f}}{}^{\ov{ca}}F^{\un{c}}{}_{\ov{de}}F^{\un{f}\ov{e}}{}_{\ov{f}}F^{\un{d}\ov{fd}}\colon -2\times6$;\allowbreak\ 
$F_{\un{abc}}F^{\un{a}}{}_{\un{de}}F_{\un{f}\ov{ab}}F^{\un{e}\ov{b}}{}_{\ov{c}}F^{\un{f}\ov{c}}{}_{\ov{d}}F^{\un{b}\ov{da}}F^{\un{c}}{}_{\ov{ef}}F^{\un{d}\ov{fe}}\colon 2\times24$;\allowbreak\ 
$F_{\un{abc}}F^{\un{a}}{}_{\un{de}}F_{\un{f}\ov{ab}}F^{\un{e}\ov{b}}{}_{\ov{c}}F^{\un{b}\ov{c}}{}_{\ov{d}}F^{\un{f}\ov{da}}F^{\un{c}}{}_{\ov{ef}}F^{\un{d}\ov{fe}}\colon -2\times48$;\allowbreak\ 
$F_{\un{abc}}F_{\un{def}}F^{\un{a}}{}_{\ov{ab}}F^{\un{f}\ov{b}}{}_{\ov{c}}F^{\un{b}\ov{ca}}F^{\un{c}}{}_{\ov{de}}F^{\un{e}\ov{e}}{}_{\ov{f}}F^{\un{d}\ov{fd}}\colon -4\times12$;\allowbreak\ 
$F_{\un{abc}}F^{\un{a}}{}_{\un{de}}F^{\un{b}}{}_{\ov{ab}}F^{\un{d}\ov{ba}}F^{\un{c}}{}_{\ov{cd}}F_{\un{f}}{}^{\ov{dc}}F^{\un{e}}{}_{\ov{ef}}F^{\un{f}\ov{fe}}\colon \tfrac{1}{4}\times(-48)$;\allowbreak\ 
$F_{\un{abc}}F^{\un{b}}{}_{\ov{ab}}F_{\un{d}}{}^{\ov{b}}{}_{\ov{c}}F^{\un{a}\ov{ca}}F^{\un{c}}{}_{\un{ef}}F^{\un{e}}{}_{\ov{de}}F^{\un{d}\ov{e}}{}_{\ov{f}}F^{\un{f}\ov{fd}}\colon 2\times(-12)$;\allowbreak\ 
$F_{\un{abc}}F^{\un{a}}{}_{\un{de}}F^{\un{b}}{}_{\ov{ab}}F^{\un{e}\ov{b}}{}_{\ov{c}}F_{\un{f}}{}^{\ov{c}}{}_{\ov{d}}F^{\un{f}\ov{d}}{}_{\ov{e}}F^{\un{d}\ov{e}}{}_{\ov{f}}F^{\un{c}\ov{fa}}\colon -16\times12$;\allowbreak\ 
$F_{\un{abc}}F^{\un{a}}{}_{\un{de}}F^{\un{b}}{}_{\ov{ab}}F^{\un{e}\ov{b}}{}_{\ov{c}}F_{\un{f}}{}^{\ov{c}}{}_{\ov{d}}F^{\un{d}\ov{d}}{}_{\ov{e}}F^{\un{f}\ov{e}}{}_{\ov{f}}F^{\un{c}\ov{fa}}\colon 32\times6$;\allowbreak\ 
$F_{\un{abc}}F_{\un{def}}F^{\un{b}}{}_{\ov{ab}}F^{\un{a}\ov{b}}{}_{\ov{c}}F^{\un{f}\ov{c}}{}_{\ov{d}}F^{\un{d}\ov{d}}{}_{\ov{e}}F^{\un{e}\ov{e}}{}_{\ov{f}}F^{\un{c}\ov{fa}}\colon 16\times(-12)$;\allowbreak\ 
$F_{\un{abc}}F_{\un{def}}F^{\un{b}}{}_{\ov{ab}}F^{\un{a}\ov{b}}{}_{\ov{c}}F^{\un{f}\ov{c}}{}_{\ov{d}}F^{\un{d}\ov{d}}{}_{\ov{e}}F^{\un{c}\ov{e}}{}_{\ov{f}}F^{\un{e}\ov{fa}}\colon -16\times(-6)$;\allowbreak\ 
$F_{\un{abc}}F^{\un{c}}{}_{\un{de}}F^{\un{b}}{}_{\ov{ab}}F^{\un{a}\ov{b}}{}_{\ov{c}}F_{\un{f}}{}^{\ov{c}}{}_{\ov{d}}F^{\un{e}\ov{d}}{}_{\ov{e}}F^{\un{d}\ov{e}}{}_{\ov{f}}F^{\un{f}\ov{fa}}\colon 8\times6$;\allowbreak\ 
$F_{\un{abc}}F^{\un{a}}{}_{\un{de}}F^{\un{b}}{}_{\ov{ab}}F^{\un{c}\ov{b}}{}_{\ov{c}}F^{\un{e}\ov{c}}{}_{\ov{d}}F^{\un{d}\ov{d}}{}_{\ov{e}}F_{\un{f}}{}^{\ov{e}}{}_{\ov{f}}F^{\un{f}\ov{fa}}\colon 24\times(-12)$.
\end{flushleft}
\paragraph*{$p^{5}r^{3}$ (3 terms, sum $-144$).}\nopagebreak
\begin{flushleft}\footnotesize\setlength{\baselineskip}{14pt}
$F_{\un{abc}}F^{\un{c}}{}_{\un{de}}F^{\un{a}}{}_{\un{fg}}F^{\un{b}}{}_{\ov{ab}}F^{\un{g}\ov{b}}{}_{\ov{c}}F^{\un{d}\ov{ca}}F^{\un{e}}{}_{\ov{de}}F^{\un{f}\ov{ed}}\colon -2\times12$;\allowbreak\ 
$F_{\un{abc}}F^{\un{a}}{}_{\un{de}}F^{\un{b}}{}_{\ov{ab}}F^{\un{d}\ov{ba}}F^{\un{e}}{}_{\un{fg}}F^{\un{c}}{}_{\ov{cd}}F^{\un{g}\ov{d}}{}_{\ov{e}}F^{\un{f}\ov{ec}}\colon 1\times(-24)$;\allowbreak\ 
$F_{\un{abc}}F^{\un{a}}{}_{\un{de}}F^{\un{c}}{}_{\un{fg}}F^{\un{b}}{}_{\ov{ab}}F^{\un{g}\ov{b}}{}_{\ov{c}}F^{\un{f}\ov{c}}{}_{\ov{d}}F^{\un{d}\ov{d}}{}_{\ov{e}}F^{\un{e}\ov{ea}}\colon -16\times6$.
\end{flushleft}
\paragraph*{$p^{6}q^{2}$ (65 terms, sum $-1524$).}\nopagebreak
\begin{flushleft}\footnotesize\setlength{\baselineskip}{14pt}
$F_{\un{a}\ov{a}\un{b}}F^{\un{a}\ov{a}}{}_{\un{c}}F^{\un{b}}{}_{\ov{bc}}F_{\un{d}}{}^{\ov{cb}}F^{\un{c}}{}_{\ov{de}}F_{\un{e}}{}^{\ov{ed}}F^{\un{e}}{}_{\ov{fg}}F^{\un{d}\ov{gf}}\colon -\tfrac{1}{4}\times48$;\allowbreak\ 
$F_{\un{a}\ov{a}\un{b}}F^{\un{a}\ov{a}}{}_{\un{c}}F^{\un{b}}{}_{\ov{bc}}F_{\un{d}}{}^{\ov{c}}{}_{\ov{d}}F_{\un{e}}{}^{\ov{db}}F^{\un{c}}{}_{\ov{ef}}F^{\un{e}\ov{f}}{}_{\ov{g}}F^{\un{d}\ov{ge}}\colon -3\times12$;\allowbreak\ 
$F_{\un{a}\ov{ab}}F^{\un{a}\ov{b}}{}_{\ov{c}}F^{\ov{c}}{}_{\un{bc}}F^{\ov{a}}{}_{\un{de}}F^{\un{b}}{}_{\ov{de}}F^{\un{d}\ov{ed}}F^{\un{c}}{}_{\ov{fg}}F^{\un{e}\ov{gf}}\colon -\tfrac{1}{2}\times48$;\allowbreak\ 
$F_{\un{a}\ov{ab}}F_{\un{b}}{}^{\ov{b}}{}_{\ov{c}}F^{\ov{c}}{}_{\un{cd}}F^{\ov{a}}{}_{\un{e}}{}^{\un{d}}F^{\un{a}}{}_{\ov{de}}F^{\un{b}\ov{ed}}F^{\un{c}}{}_{\ov{fg}}F^{\un{e}\ov{gf}}\colon -\tfrac{1}{2}\times48$;\allowbreak\ 
$F_{\un{a}\ov{ab}}F^{\ov{b}}{}_{\un{b}}{}^{\un{a}}F_{\ov{c}\un{cd}}F_{\un{e}}{}^{\ov{ca}}F^{\un{b}}{}_{\ov{de}}F^{\un{c}\ov{ed}}F^{\un{d}}{}_{\ov{fg}}F^{\un{e}\ov{gf}}\colon -1\times48$;\allowbreak\ 
$F_{\un{a}\ov{ab}}F^{\ov{b}}{}_{\un{b}}{}^{\un{a}}F^{\ov{a}}{}_{\un{cd}}F^{\un{b}}{}_{\ov{cd}}F^{\un{c}\ov{d}}{}_{\ov{e}}F_{\un{e}}{}^{\ov{ec}}F^{\un{e}}{}_{\ov{fg}}F^{\un{d}\ov{gf}}\colon 4\times(-24)$;\allowbreak\ 
$F_{\un{a}\ov{ab}}F^{\ov{b}}{}_{\un{b}}{}^{\un{a}}F^{\ov{a}}{}_{\un{cd}}F^{\un{b}}{}_{\ov{cd}}F_{\un{e}}{}^{\ov{dc}}F^{\un{d}}{}_{\ov{ef}}F^{\un{e}\ov{f}}{}_{\ov{g}}F^{\un{c}\ov{ge}}\colon 2\times(-24)$;\allowbreak\ 
$F_{\un{a}\ov{ab}}F^{\ov{b}}{}_{\un{bc}}F^{\ov{a}}{}_{\un{de}}F^{\un{a}}{}_{\ov{cd}}F^{\un{c}\ov{dc}}F^{\un{b}}{}_{\ov{ef}}F^{\un{d}\ov{f}}{}_{\ov{g}}F^{\un{e}\ov{ge}}\colon 2\times(-24)$;\allowbreak\ 
$F_{\ov{a}\un{ab}}F^{\ov{a}}{}_{\un{cd}}F^{\un{a}}{}_{\ov{bc}}F_{\un{e}}{}^{\ov{c}}{}_{\ov{d}}F^{\un{b}\ov{db}}F^{\un{d}}{}_{\ov{ef}}F^{\un{e}\ov{f}}{}_{\ov{g}}F^{\un{c}\ov{ge}}\colon -2\times12$;\allowbreak\ 
$F_{\ov{a}\un{ab}}F^{\ov{a}}{}_{\un{c}}{}^{\un{b}}F^{\un{a}}{}_{\ov{bc}}F_{\un{d}}{}^{\ov{cb}}F^{\un{c}}{}_{\ov{de}}F_{\un{e}}{}^{\ov{e}}{}_{\ov{f}}F^{\un{d}\ov{f}}{}_{\ov{g}}F^{\un{e}\ov{gd}}\colon 4\times24$;\allowbreak\ 
$F_{\ov{a}\un{ab}}F^{\ov{a}}{}_{\un{c}}{}^{\un{b}}F^{\un{a}}{}_{\ov{bc}}F_{\un{d}}{}^{\ov{cb}}F^{\un{c}}{}_{\ov{de}}F^{\un{d}\ov{e}}{}_{\ov{f}}F_{\un{e}}{}^{\ov{f}}{}_{\ov{g}}F^{\un{e}\ov{gd}}\colon -4\times48$;\allowbreak\ 
$F_{\ov{a}\un{ab}}F^{\ov{a}}{}_{\un{cd}}F^{\un{a}}{}_{\ov{bc}}F_{\un{e}}{}^{\ov{c}}{}_{\ov{d}}F^{\un{c}\ov{d}}{}_{\ov{e}}F^{\un{e}\ov{eb}}F^{\un{b}}{}_{\ov{fg}}F^{\un{d}\ov{gf}}\colon 3\times24$;\allowbreak\ 
$F_{\ov{a}\un{ab}}F^{\ov{a}}{}_{\un{cd}}F^{\un{a}}{}_{\ov{bc}}F_{\un{e}}{}^{\ov{c}}{}_{\ov{d}}F^{\un{e}\ov{d}}{}_{\ov{e}}F^{\un{c}\ov{eb}}F^{\un{b}}{}_{\ov{fg}}F^{\un{d}\ov{gf}}\colon -3\times48$;\allowbreak\ 
$F_{\un{a}\ov{ab}}F_{\un{b}}{}^{\ov{b}}{}_{\ov{c}}F^{\ov{c}}{}_{\un{c}}{}^{\un{a}}F^{\ov{a}}{}_{\un{de}}F^{\un{c}}{}_{\ov{de}}F^{\un{d}\ov{ed}}F^{\un{b}}{}_{\ov{fg}}F^{\un{e}\ov{gf}}\colon 2\times24$;\allowbreak\ 
$F_{\un{a}\ov{ab}}F^{\ov{b}}{}_{\un{bc}}F^{\ov{a}}{}_{\un{d}}{}^{\un{c}}F^{\un{b}}{}_{\ov{cd}}F_{\un{e}}{}^{\ov{d}}{}_{\ov{e}}F^{\un{a}\ov{ec}}F^{\un{e}}{}_{\ov{fg}}F^{\un{d}\ov{gf}}\colon -4\times(-12)$;\allowbreak\ 
$F_{\un{a}\ov{ab}}F^{\ov{b}}{}_{\un{bc}}F^{\ov{a}}{}_{\un{d}}{}^{\un{c}}F_{\un{e}\ov{cd}}F^{\un{a}\ov{dc}}F^{\un{b}}{}_{\ov{ef}}F^{\un{d}\ov{f}}{}_{\ov{g}}F^{\un{e}\ov{ge}}\colon -2\times(-12)$;\allowbreak\ 
$F_{\un{a}\ov{a}\un{b}}F_{\un{c}}{}^{\ov{a}}{}_{\un{d}}F^{\un{b}}{}_{\ov{bc}}F^{\un{d}\ov{cb}}F^{\un{a}}{}_{\ov{de}}F_{\un{e}}{}^{\ov{ed}}F^{\un{c}}{}_{\ov{fg}}F^{\un{e}\ov{gf}}\colon -\tfrac{1}{4}\times48$;\allowbreak\ 
$F_{\un{a}\ov{a}\un{b}}F^{\un{a}\ov{a}}{}_{\un{c}}F^{\un{b}}{}_{\ov{bc}}F_{\un{d}}{}^{\ov{c}}{}_{\ov{d}}F^{\un{c}\ov{d}}{}_{\ov{e}}F_{\un{e}}{}^{\ov{eb}}F^{\un{d}}{}_{\ov{fg}}F^{\un{e}\ov{gf}}\colon 2\times24$;\allowbreak\ 
$F_{\un{a}\ov{a}\un{b}}F^{\un{a}\ov{a}}{}_{\un{c}}F^{\un{b}}{}_{\ov{bc}}F_{\un{d}}{}^{\ov{c}}{}_{\ov{d}}F_{\un{e}}{}^{\ov{d}}{}_{\ov{e}}F^{\un{e}\ov{e}}{}_{\ov{f}}F^{\un{d}\ov{f}}{}_{\ov{g}}F^{\un{c}\ov{gb}}\colon -8\times48$;\allowbreak\ 
$F_{\un{a}\ov{a}\un{b}}F^{\un{a}\ov{a}}{}_{\un{c}}F^{\un{b}}{}_{\ov{bc}}F_{\un{d}}{}^{\ov{c}}{}_{\ov{d}}F_{\un{e}}{}^{\ov{d}}{}_{\ov{e}}F^{\un{d}\ov{e}}{}_{\ov{f}}F^{\un{e}\ov{f}}{}_{\ov{g}}F^{\un{c}\ov{gb}}\colon 16\times24$;\allowbreak\ 
$F_{\un{a}\ov{a}\un{b}}F^{\un{a}\ov{a}}{}_{\un{c}}F^{\un{b}}{}_{\ov{bc}}F_{\un{d}}{}^{\ov{c}}{}_{\ov{d}}F_{\un{e}}{}^{\ov{d}}{}_{\ov{e}}F^{\un{c}\ov{e}}{}_{\ov{f}}F^{\un{e}\ov{f}}{}_{\ov{g}}F^{\un{d}\ov{gb}}\colon -12\times12$;\allowbreak\ 
$F_{\un{a}\ov{a}\un{b}}F^{\un{a}\ov{a}}{}_{\un{c}}F^{\un{b}}{}_{\ov{bc}}F_{\un{d}}{}^{\ov{c}}{}_{\ov{d}}F^{\un{c}\ov{d}}{}_{\ov{e}}F^{\un{d}\ov{e}}{}_{\ov{f}}F_{\un{e}}{}^{\ov{f}}{}_{\ov{g}}F^{\un{e}\ov{gb}}\colon 40\times24$;\allowbreak\ 
$F_{\un{a}\ov{a}\un{b}}F^{\un{a}\ov{a}}{}_{\un{c}}F^{\un{b}}{}_{\ov{bc}}F_{\un{d}}{}^{\ov{c}}{}_{\ov{d}}F^{\un{c}\ov{d}}{}_{\ov{e}}F_{\un{e}}{}^{\ov{e}}{}_{\ov{f}}F^{\un{d}\ov{f}}{}_{\ov{g}}F^{\un{e}\ov{gb}}\colon -16\times12$;\allowbreak\ 
$F_{\un{a}\ov{a}\un{b}}F^{\un{a}\ov{a}}{}_{\un{c}}F^{\un{b}}{}_{\ov{bc}}F_{\un{d}}{}^{\ov{c}}{}_{\ov{d}}F_{\un{e}}{}^{\ov{d}}{}_{\ov{e}}F^{\un{c}\ov{eb}}F^{\un{d}}{}_{\ov{fg}}F^{\un{e}\ov{gf}}\colon -2\times48$;\allowbreak\ 
$F_{\un{a}\ov{a}\un{b}}F^{\un{a}\ov{a}}{}_{\un{c}}F^{\un{b}}{}_{\ov{bc}}F_{\un{d}}{}^{\ov{c}}{}_{\ov{d}}F^{\un{d}\ov{d}}{}_{\ov{e}}F^{\un{c}\ov{e}}{}_{\ov{f}}F_{\un{e}}{}^{\ov{f}}{}_{\ov{g}}F^{\un{e}\ov{gb}}\colon -6\times48$;\allowbreak\ 
$F_{\un{a}\ov{a}\un{b}}F^{\un{a}\ov{a}}{}_{\un{c}}F^{\un{b}}{}_{\ov{bc}}F^{\un{c}\ov{c}}{}_{\ov{d}}F_{\un{d}}{}^{\ov{d}}{}_{\ov{e}}F^{\un{d}\ov{e}}{}_{\ov{f}}F_{\un{e}}{}^{\ov{f}}{}_{\ov{g}}F^{\un{e}\ov{gb}}\colon -14\times48$;\allowbreak\ 
$F_{\un{a}\ov{ab}}F^{\un{a}\ov{b}}{}_{\ov{c}}F^{\ov{c}}{}_{\un{bc}}F^{\ov{a}}{}_{\un{d}}{}^{\un{c}}F^{\un{b}}{}_{\ov{de}}F_{\un{e}}{}^{\ov{ed}}F^{\un{d}}{}_{\ov{fg}}F^{\un{e}\ov{gf}}\colon -\tfrac{1}{2}\times48$;\allowbreak\ 
$F_{\un{a}\ov{ab}}F^{\un{a}\ov{b}}{}_{\ov{c}}F^{\ov{c}}{}_{\un{bc}}F^{\ov{a}}{}_{\un{d}}{}^{\un{c}}F^{\un{b}}{}_{\ov{de}}F_{\un{e}}{}^{\ov{e}}{}_{\ov{f}}F^{\un{d}\ov{f}}{}_{\ov{g}}F^{\un{e}\ov{gd}}\colon 6\times24$;\allowbreak\ 
$F_{\un{a}\ov{ab}}F^{\un{a}\ov{b}}{}_{\ov{c}}F^{\ov{c}}{}_{\un{bc}}F^{\ov{a}}{}_{\un{d}}{}^{\un{c}}F^{\un{b}}{}_{\ov{de}}F_{\un{e}}{}^{\ov{e}}{}_{\ov{f}}F^{\un{e}\ov{f}}{}_{\ov{g}}F^{\un{d}\ov{gd}}\colon -6\times48$;\allowbreak\ 
$F_{\un{a}\ov{ab}}F^{\ov{b}}{}_{\un{b}}{}^{\un{a}}F_{\ov{c}\un{cd}}F^{\un{d}\ov{ca}}F^{\un{b}}{}_{\ov{de}}F_{\un{e}}{}^{\ov{ed}}F^{\un{c}}{}_{\ov{fg}}F^{\un{e}\ov{gf}}\colon -\tfrac{1}{2}\times48$;\allowbreak\ 
$F_{\un{a}\ov{ab}}F^{\ov{b}}{}_{\un{b}}{}^{\un{a}}F_{\ov{c}\un{cd}}F^{\un{d}\ov{ca}}F^{\un{b}}{}_{\ov{de}}F_{\un{e}}{}^{\ov{e}}{}_{\ov{f}}F^{\un{c}\ov{f}}{}_{\ov{g}}F^{\un{e}\ov{gd}}\colon 8\times24$;\allowbreak\ 
$F_{\un{a}\ov{ab}}F^{\ov{b}}{}_{\un{b}}{}^{\un{a}}F_{\ov{c}\un{cd}}F^{\un{d}\ov{ca}}F^{\un{b}}{}_{\ov{de}}F_{\un{e}}{}^{\ov{e}}{}_{\ov{f}}F^{\un{e}\ov{f}}{}_{\ov{g}}F^{\un{c}\ov{gd}}\colon -8\times48$;\allowbreak\ 
$F_{\un{a}\ov{ab}}F^{\ov{b}}{}_{\un{b}}{}^{\un{a}}F^{\ov{a}}{}_{\un{cd}}F^{\un{b}}{}_{\ov{cd}}F_{\un{e}}{}^{\ov{d}}{}_{\ov{e}}F^{\un{c}\ov{e}}{}_{\ov{f}}F^{\un{e}\ov{f}}{}_{\ov{g}}F^{\un{d}\ov{gc}}\colon -24\times(-12)$;\allowbreak\ 
$F_{\un{a}\ov{ab}}F^{\ov{b}}{}_{\un{b}}{}^{\un{a}}F^{\ov{a}}{}_{\un{cd}}F^{\un{b}}{}_{\ov{cd}}F_{\un{e}}{}^{\ov{d}}{}_{\ov{e}}F^{\un{c}\ov{e}}{}_{\ov{f}}F^{\un{d}\ov{f}}{}_{\ov{g}}F^{\un{e}\ov{gc}}\colon -12\times(-12)$;\allowbreak\ 
$F_{\un{a}\ov{ab}}F^{\ov{b}}{}_{\un{b}}{}^{\un{a}}F^{\ov{a}}{}_{\un{cd}}F^{\un{b}}{}_{\ov{cd}}F_{\un{e}}{}^{\ov{d}}{}_{\ov{e}}F^{\un{e}\ov{e}}{}_{\ov{f}}F^{\un{d}\ov{f}}{}_{\ov{g}}F^{\un{c}\ov{gc}}\colon -24\times24$;\allowbreak\ 
$F_{\un{a}\ov{ab}}F^{\ov{b}}{}_{\un{b}}{}^{\un{a}}F^{\ov{a}}{}_{\un{cd}}F^{\un{b}}{}_{\ov{cd}}F^{\un{d}\ov{d}}{}_{\ov{e}}F_{\un{e}}{}^{\ov{e}}{}_{\ov{f}}F^{\un{e}\ov{f}}{}_{\ov{g}}F^{\un{c}\ov{gc}}\colon -12\times24$;\allowbreak\ 
$F_{\un{a}\ov{ab}}F_{\un{b}}{}^{\ov{b}}{}_{\ov{c}}F^{\un{a}\ov{c}}{}_{\ov{d}}F_{\un{c}}{}^{\ov{d}}{}_{\ov{e}}F^{\ov{e}}{}_{\un{d}}{}^{\un{b}}F^{\ov{a}}{}_{\un{e}}{}^{\un{c}}F^{\un{d}}{}_{\ov{fg}}F^{\un{e}\ov{gf}}\colon -8\times12$;\allowbreak\ 
$F_{\un{a}\ov{ab}}F_{\un{b}}{}^{\ov{b}}{}_{\ov{c}}F^{\un{a}\ov{c}}{}_{\ov{d}}F^{\ov{d}}{}_{\un{cd}}F^{\ov{a}}{}_{\un{e}}{}^{\un{d}}F^{\un{c}}{}_{\ov{ef}}F^{\un{e}\ov{f}}{}_{\ov{g}}F^{\un{b}\ov{ge}}\colon 8\times(-6)$;\allowbreak\ 
$F_{\un{a}\ov{ab}}F_{\un{b}}{}^{\ov{b}}{}_{\ov{c}}F^{\ov{c}}{}_{\un{c}}{}^{\un{a}}F_{\ov{d}\un{de}}F^{\un{b}\ov{d}}{}_{\ov{e}}F^{\un{e}\ov{ea}}F^{\un{c}}{}_{\ov{fg}}F^{\un{d}\ov{gf}}\colon -4\times12$;\allowbreak\ 
$F_{\un{a}\ov{ab}}F_{\un{b}}{}^{\ov{b}}{}_{\ov{c}}F^{\ov{c}}{}_{\un{c}}{}^{\un{a}}F_{\ov{d}\un{d}}{}^{\un{b}}F_{\un{e}}{}^{\ov{da}}F^{\un{c}}{}_{\ov{ef}}F^{\un{d}\ov{f}}{}_{\ov{g}}F^{\un{e}\ov{ge}}\colon 16\times(-6)$;\allowbreak\ 
$F_{\un{a}\ov{ab}}F_{\un{b}}{}^{\ov{b}}{}_{\ov{c}}F^{\ov{c}}{}_{\un{c}}{}^{\un{a}}F^{\ov{a}}{}_{\un{de}}F^{\un{c}}{}_{\ov{de}}F^{\un{b}\ov{e}}{}_{\ov{f}}F^{\un{d}\ov{f}}{}_{\ov{g}}F^{\un{e}\ov{gd}}\colon -16\times(-6)$;\allowbreak\ 
$F_{\un{a}\ov{ab}}F^{\ov{b}}{}_{\un{bc}}F_{\ov{c}\un{d}}{}^{\un{c}}F_{\un{e}}{}^{\ov{ca}}F^{\un{b}}{}_{\ov{de}}F^{\un{e}\ov{e}}{}_{\ov{f}}F^{\un{d}\ov{f}}{}_{\ov{g}}F^{\un{a}\ov{gd}}\colon 8\times18$;\allowbreak\ 
$F_{\un{a}\ov{ab}}F^{\ov{b}}{}_{\un{bc}}F_{\ov{c}\un{d}}{}^{\un{c}}F_{\un{e}}{}^{\ov{ca}}F^{\un{b}}{}_{\ov{de}}F^{\un{d}\ov{e}}{}_{\ov{f}}F^{\un{e}\ov{f}}{}_{\ov{g}}F^{\un{a}\ov{gd}}\colon -8\times24$;\allowbreak\ 
$F_{\ov{a}\un{ab}}F_{\un{c}}{}^{\ov{a}}{}_{\ov{b}}F^{\ov{b}}{}_{\un{d}}{}^{\un{b}}F^{\un{a}}{}_{\ov{cd}}F_{\un{e}}{}^{\ov{d}}{}_{\ov{e}}F^{\un{e}\ov{e}}{}_{\ov{f}}F^{\un{d}\ov{f}}{}_{\ov{g}}F^{\un{c}\ov{gc}}\colon 12\times12$;\allowbreak\ 
$F_{\ov{a}\un{ab}}F_{\un{c}}{}^{\ov{a}}{}_{\ov{b}}F^{\ov{b}}{}_{\un{d}}{}^{\un{b}}F^{\un{a}}{}_{\ov{cd}}F_{\un{e}}{}^{\ov{d}}{}_{\ov{e}}F^{\un{c}\ov{e}}{}_{\ov{f}}F^{\un{d}\ov{f}}{}_{\ov{g}}F^{\un{e}\ov{gc}}\colon 24\times(-6)$;\allowbreak\ 
$F_{\ov{a}\un{ab}}F_{\un{c}}{}^{\ov{a}}{}_{\ov{b}}F^{\ov{b}}{}_{\un{d}}{}^{\un{b}}F^{\un{a}}{}_{\ov{cd}}F_{\un{e}}{}^{\ov{d}}{}_{\ov{e}}F^{\un{c}\ov{e}}{}_{\ov{f}}F^{\un{e}\ov{f}}{}_{\ov{g}}F^{\un{d}\ov{gc}}\colon 12\times(-6)$;\allowbreak\ 
$F_{\un{a}\ov{ab}}F_{\un{b}}{}^{\ov{b}}{}_{\ov{c}}F^{\un{a}\ov{c}}{}_{\ov{d}}F^{\un{b}\ov{d}}{}_{\ov{e}}F^{\ov{e}}{}_{\un{cd}}F^{\ov{a}}{}_{\un{e}}{}^{\un{d}}F^{\un{c}}{}_{\ov{fg}}F^{\un{e}\ov{gf}}\colon 4\times24$;\allowbreak\ 
$F_{\un{a}\ov{ab}}F_{\un{b}}{}^{\ov{b}}{}_{\ov{c}}F^{\un{a}\ov{c}}{}_{\ov{d}}F^{\ov{d}}{}_{\un{c}}{}^{\un{b}}F_{\ov{e}\un{de}}F^{\un{e}\ov{ea}}F^{\un{c}}{}_{\ov{fg}}F^{\un{d}\ov{gf}}\colon 8\times24$;\allowbreak\ 
$F_{\un{a}\ov{ab}}F_{\un{b}}{}^{\ov{b}}{}_{\ov{c}}F^{\un{a}\ov{c}}{}_{\ov{d}}F^{\ov{d}}{}_{\un{c}}{}^{\un{b}}F^{\ov{a}}{}_{\un{de}}F^{\un{c}}{}_{\ov{ef}}F^{\un{d}\ov{f}}{}_{\ov{g}}F^{\un{e}\ov{ge}}\colon -16\times(-12)$;\allowbreak\ 
$F_{\un{a}\ov{ab}}F_{\un{b}}{}^{\ov{b}}{}_{\ov{c}}F^{\ov{c}}{}_{\un{c}}{}^{\un{a}}F_{\ov{d}\un{d}}{}^{\un{b}}F_{\un{e}}{}^{\ov{d}}{}_{\ov{e}}F^{\un{e}\ov{ea}}F^{\un{c}}{}_{\ov{fg}}F^{\un{d}\ov{gf}}\colon 8\times24$;\allowbreak\ 
$F_{\un{a}\ov{ab}}F_{\un{b}}{}^{\ov{b}}{}_{\ov{c}}F^{\ov{c}}{}_{\un{c}}{}^{\un{a}}F_{\ov{d}\un{de}}F^{\un{e}\ov{da}}F^{\un{c}}{}_{\ov{ef}}F^{\un{d}\ov{f}}{}_{\ov{g}}F^{\un{b}\ov{ge}}\colon -16\times(-12)$;\allowbreak\ 
$F_{\un{a}\ov{ab}}F^{\ov{b}}{}_{\un{bc}}F_{\ov{c}\un{d}}{}^{\un{a}}F^{\un{c}\ov{c}}{}_{\ov{d}}F_{\un{e}}{}^{\ov{d}}{}_{\ov{e}}F^{\un{e}\ov{ea}}F^{\un{b}}{}_{\ov{fg}}F^{\un{d}\ov{gf}}\colon 4\times24$;\allowbreak\ 
$F_{\un{a}\ov{ab}}F^{\ov{b}}{}_{\un{bc}}F_{\ov{c}\un{d}}{}^{\un{c}}F_{\un{e}}{}^{\ov{c}}{}_{\ov{d}}F^{\un{e}\ov{da}}F^{\un{b}}{}_{\ov{ef}}F^{\un{d}\ov{f}}{}_{\ov{g}}F^{\un{a}\ov{ge}}\colon -16\times(-12)$;\allowbreak\ 
$F_{\ov{a}\un{ab}}F_{\ov{b}\un{cd}}F_{\un{e}}{}^{\ov{b}}{}_{\ov{c}}F^{\un{e}\ov{ca}}F^{\un{a}}{}_{\ov{de}}F^{\un{b}\ov{e}}{}_{\ov{f}}F^{\un{c}\ov{f}}{}_{\ov{g}}F^{\un{d}\ov{gd}}\colon 4\times(-12)$;\allowbreak\ 
$F_{\ov{a}\un{ab}}F_{\un{c}}{}^{\ov{a}}{}_{\ov{b}}F^{\un{b}\ov{b}}{}_{\ov{c}}F^{\ov{c}}{}_{\un{d}}{}^{\un{c}}F^{\un{a}}{}_{\ov{de}}F_{\un{e}}{}^{\ov{e}}{}_{\ov{f}}F^{\un{d}\ov{f}}{}_{\ov{g}}F^{\un{e}\ov{gd}}\colon -12\times12$;\allowbreak\ 
$F_{\ov{a}\un{ab}}F_{\un{c}}{}^{\ov{a}}{}_{\ov{b}}F^{\un{b}\ov{b}}{}_{\ov{c}}F^{\ov{c}}{}_{\un{d}}{}^{\un{c}}F^{\un{a}}{}_{\ov{de}}F_{\un{e}}{}^{\ov{e}}{}_{\ov{f}}F^{\un{e}\ov{f}}{}_{\ov{g}}F^{\un{d}\ov{gd}}\colon 12\times24$;\allowbreak\ 
$F_{\ov{a}\un{ab}}F_{\un{c}}{}^{\ov{a}}{}_{\ov{b}}F^{\ov{b}}{}_{\un{d}}{}^{\un{b}}F^{\un{a}}{}_{\ov{cd}}F_{\un{e}}{}^{\ov{d}}{}_{\ov{e}}F^{\un{e}\ov{e}}{}_{\ov{f}}F^{\un{c}\ov{f}}{}_{\ov{g}}F^{\un{d}\ov{gc}}\colon -24\times(-12)$;\allowbreak\ 
$F_{\un{a}\ov{ab}}F_{\un{b}}{}^{\ov{b}}{}_{\ov{c}}F_{\un{c}}{}^{\ov{c}}{}_{\ov{d}}F^{\un{c}\ov{d}}{}_{\ov{e}}F^{\ov{e}}{}_{\un{d}}{}^{\un{b}}F^{\ov{a}}{}_{\un{e}}{}^{\un{a}}F^{\un{d}}{}_{\ov{fg}}F^{\un{e}\ov{gf}}\colon -4\times48$;\allowbreak\ 
$F_{\un{a}\ov{ab}}F_{\un{b}}{}^{\ov{b}}{}_{\ov{c}}F_{\un{c}}{}^{\ov{c}}{}_{\ov{d}}F^{\ov{d}}{}_{\un{d}}{}^{\un{c}}F^{\ov{a}}{}_{\un{e}}{}^{\un{a}}F^{\un{d}}{}_{\ov{ef}}F^{\un{e}\ov{f}}{}_{\ov{g}}F^{\un{b}\ov{ge}}\colon 4\times(-24)$;\allowbreak\ 
$F_{\un{a}\ov{ab}}F_{\un{b}}{}^{\ov{b}}{}_{\ov{c}}F^{\ov{c}}{}_{\un{cd}}F_{\ov{d}\un{e}}{}^{\un{d}}F^{\un{b}\ov{d}}{}_{\ov{e}}F^{\un{a}\ov{ea}}F^{\un{c}}{}_{\ov{fg}}F^{\un{e}\ov{gf}}\colon -2\times48$;\allowbreak\ 
$F_{\un{a}\ov{ab}}F_{\un{b}}{}^{\ov{b}}{}_{\ov{c}}F^{\ov{c}}{}_{\un{cd}}F_{\ov{d}\un{e}}{}^{\un{b}}F^{\un{a}\ov{da}}F^{\un{c}}{}_{\ov{ef}}F^{\un{e}\ov{f}}{}_{\ov{g}}F^{\un{d}\ov{ge}}\colon 8\times(-24)$;\allowbreak\ 
$F_{\un{a}\ov{ab}}F_{\un{b}}{}^{\ov{b}}{}_{\ov{c}}F^{\un{b}\ov{c}}{}_{\ov{d}}F_{\un{c}}{}^{\ov{d}}{}_{\ov{e}}F^{\ov{e}}{}_{\un{d}}{}^{\un{c}}F^{\ov{a}}{}_{\un{e}}{}^{\un{a}}F^{\un{d}}{}_{\ov{fg}}F^{\un{e}\ov{gf}}\colon -3\times48$;\allowbreak\ 
$F_{\un{a}\ov{ab}}F_{\un{b}}{}^{\ov{b}}{}_{\ov{c}}F^{\un{b}\ov{c}}{}_{\ov{d}}F^{\ov{d}}{}_{\un{cd}}F_{\ov{e}\un{e}}{}^{\un{d}}F^{\un{a}\ov{ea}}F^{\un{c}}{}_{\ov{fg}}F^{\un{e}\ov{gf}}\colon -3\times48$;\allowbreak\ 
$F_{\un{a}\ov{ab}}F_{\un{b}}{}^{\ov{b}}{}_{\ov{c}}F^{\un{b}\ov{c}}{}_{\ov{d}}F^{\ov{d}}{}_{\un{cd}}F^{\ov{a}}{}_{\un{e}}{}^{\un{a}}F^{\un{c}}{}_{\ov{ef}}F^{\un{e}\ov{f}}{}_{\ov{g}}F^{\un{d}\ov{ge}}\colon 12\times(-24)$;\allowbreak\ 
$F_{\un{a}\ov{ab}}F_{\un{b}}{}^{\ov{b}}{}_{\ov{c}}F^{\ov{c}}{}_{\un{c}}{}^{\un{a}}F^{\ov{a}}{}_{\un{d}}{}^{\un{b}}F^{\un{c}}{}_{\ov{de}}F_{\un{e}}{}^{\ov{ed}}F^{\un{d}}{}_{\ov{fg}}F^{\un{e}\ov{gf}}\colon 1\times24$.
\end{flushleft}
\paragraph*{$p^{5}q^{2}r$ (46 terms, sum $-1920$).}\nopagebreak
\begin{flushleft}\footnotesize\setlength{\baselineskip}{14pt}
$F_{\un{a}\ov{a}\un{b}}F^{\un{a}\ov{a}}{}_{\un{c}}F_{\un{def}}F^{\un{b}}{}_{\ov{bc}}F^{\un{f}\ov{c}}{}_{\ov{d}}F^{\un{e}\ov{db}}F^{\un{c}}{}_{\ov{ef}}F^{\un{d}\ov{fe}}\colon -3\times24$;\allowbreak\ 
$F_{\un{a}\ov{a}\un{b}}F^{\un{a}\ov{a}}{}_{\un{c}}F^{\un{c}}{}_{\un{de}}F^{\un{b}}{}_{\ov{bc}}F^{\un{e}\ov{c}}{}_{\ov{d}}F_{\un{f}}{}^{\ov{db}}F^{\un{f}}{}_{\ov{ef}}F^{\un{d}\ov{fe}}\colon -2\times24$;\allowbreak\ 
$F_{\un{abc}}F^{\un{b}}{}_{\ov{ab}}F^{\ov{b}}{}_{\un{d}}{}^{\un{c}}F^{\ov{a}}{}_{\un{ef}}F^{\un{d}}{}_{\ov{cd}}F^{\un{e}\ov{dc}}F^{\un{a}}{}_{\ov{ef}}F^{\un{f}\ov{fe}}\colon 2\times(-24)$;\allowbreak\ 
$F_{\un{abc}}F_{\un{d}\ov{ab}}F^{\ov{b}}{}_{\un{e}}{}^{\un{c}}F^{\ov{a}}{}_{\un{f}}{}^{\un{a}}F^{\un{b}}{}_{\ov{cd}}F^{\un{d}\ov{dc}}F^{\un{e}}{}_{\ov{ef}}F^{\un{f}\ov{fe}}\colon 1\times(-24)$;\allowbreak\ 
$F_{\un{abc}}F_{\ov{a}\un{d}}{}^{\un{b}}F^{\ov{a}}{}_{\un{e}}{}^{\un{a}}F^{\un{d}}{}_{\ov{bc}}F_{\un{f}}{}^{\ov{c}}{}_{\ov{d}}F^{\un{c}\ov{db}}F^{\un{f}}{}_{\ov{ef}}F^{\un{e}\ov{fe}}\colon -4\times12$;\allowbreak\ 
$F_{\un{a}\ov{ab}}F^{\ov{b}}{}_{\un{b}}{}^{\un{a}}F_{\un{cde}}F^{\ov{a}}{}_{\un{f}}{}^{\un{c}}F^{\un{b}}{}_{\ov{cd}}F^{\un{d}\ov{dc}}F^{\un{e}}{}_{\ov{ef}}F^{\un{f}\ov{fe}}\colon 1\times(-48)$;\allowbreak\ 
$F_{\ov{a}\un{ab}}F_{\un{cde}}F^{\ov{a}}{}_{\un{f}}{}^{\un{c}}F^{\un{a}}{}_{\ov{bc}}F^{\un{d}\ov{c}}{}_{\ov{d}}F^{\un{b}\ov{db}}F^{\un{e}}{}_{\ov{ef}}F^{\un{f}\ov{fe}}\colon -2\times24$;\allowbreak\ 
$F_{\un{a}\ov{ab}}F^{\ov{b}}{}_{\un{bc}}F^{\un{a}}{}_{\un{de}}F^{\ov{a}}{}_{\un{f}}{}^{\un{c}}F^{\un{b}}{}_{\ov{cd}}F^{\un{d}\ov{dc}}F^{\un{e}}{}_{\ov{ef}}F^{\un{f}\ov{fe}}\colon -1\times(-24)$;\allowbreak\ 
$F_{\un{a}\ov{a}\un{b}}F_{\un{c}}{}^{\ov{a}}{}_{\un{d}}F^{\un{b}}{}_{\ov{bc}}F^{\un{d}\ov{cb}}F^{\un{c}}{}_{\un{ef}}F^{\un{a}}{}_{\ov{de}}F^{\un{f}\ov{e}}{}_{\ov{f}}F^{\un{e}\ov{fd}}\colon -3\times24$;\allowbreak\ 
$F_{\un{abc}}F_{\ov{a}\un{d}}{}^{\un{b}}F^{\ov{a}}{}_{\un{e}}{}^{\un{a}}F^{\un{c}}{}_{\ov{bc}}F_{\un{f}}{}^{\ov{cb}}F^{\un{d}}{}_{\ov{de}}F^{\un{e}\ov{e}}{}_{\ov{f}}F^{\un{f}\ov{fd}}\colon -2\times12$;\allowbreak\ 
$F_{\un{a}\ov{a}\un{b}}F^{\un{a}\ov{a}}{}_{\un{c}}F^{\un{b}}{}_{\ov{bc}}F_{\un{d}}{}^{\ov{cb}}F^{\un{c}}{}_{\un{ef}}F^{\un{e}}{}_{\ov{de}}F^{\un{d}\ov{e}}{}_{\ov{f}}F^{\un{f}\ov{fd}}\colon -1\times24$;\allowbreak\ 
$F_{\un{a}\ov{a}\un{b}}F^{\un{a}\ov{a}}{}_{\un{c}}F_{\un{def}}F^{\un{b}}{}_{\ov{bc}}F^{\un{f}\ov{c}}{}_{\ov{d}}F^{\un{d}\ov{d}}{}_{\ov{e}}F^{\un{e}\ov{e}}{}_{\ov{f}}F^{\un{c}\ov{fb}}\colon 16\times(-24)$;\allowbreak\ 
$F_{\un{a}\ov{a}\un{b}}F^{\un{a}\ov{a}}{}_{\un{c}}F_{\un{def}}F^{\un{b}}{}_{\ov{bc}}F^{\un{f}\ov{c}}{}_{\ov{d}}F^{\un{d}\ov{d}}{}_{\ov{e}}F^{\un{c}\ov{e}}{}_{\ov{f}}F^{\un{e}\ov{fb}}\colon -16\times(-12)$;\allowbreak\ 
$F_{\un{a}\ov{a}\un{b}}F^{\un{a}\ov{a}}{}_{\un{c}}F^{\un{c}}{}_{\un{de}}F^{\un{b}}{}_{\ov{bc}}F^{\un{e}\ov{c}}{}_{\ov{d}}F_{\un{f}}{}^{\ov{d}}{}_{\ov{e}}F^{\un{f}\ov{e}}{}_{\ov{f}}F^{\un{d}\ov{fb}}\colon -2\times24$;\allowbreak\ 
$F_{\un{a}\ov{a}\un{b}}F^{\un{a}\ov{a}}{}_{\un{c}}F^{\un{c}}{}_{\un{de}}F^{\un{b}}{}_{\ov{bc}}F^{\un{e}\ov{c}}{}_{\ov{d}}F_{\un{f}}{}^{\ov{d}}{}_{\ov{e}}F^{\un{d}\ov{e}}{}_{\ov{f}}F^{\un{f}\ov{fb}}\colon 4\times12$;\allowbreak\ 
$F_{\un{a}\ov{a}\un{b}}F^{\un{a}\ov{a}}{}_{\un{c}}F^{\un{c}}{}_{\un{de}}F^{\un{b}}{}_{\ov{bc}}F_{\un{f}}{}^{\ov{c}}{}_{\ov{d}}F^{\un{e}\ov{d}}{}_{\ov{e}}F^{\un{d}\ov{e}}{}_{\ov{f}}F^{\un{f}\ov{fb}}\colon 10\times12$;\allowbreak\ 
$F_{\un{a}\ov{a}\un{b}}F^{\un{a}\ov{a}}{}_{\un{c}}F^{\un{c}}{}_{\un{de}}F^{\un{b}}{}_{\ov{bc}}F^{\un{e}\ov{c}}{}_{\ov{d}}F^{\un{d}\ov{d}}{}_{\ov{e}}F_{\un{f}}{}^{\ov{e}}{}_{\ov{f}}F^{\un{f}\ov{fb}}\colon -12\times24$;\allowbreak\ 
$F_{\un{abc}}F^{\un{b}}{}_{\ov{ab}}F^{\ov{b}}{}_{\un{d}}{}^{\un{c}}F^{\ov{a}}{}_{\un{e}}{}^{\un{a}}F^{\un{d}}{}_{\ov{cd}}F_{\un{f}}{}^{\ov{dc}}F^{\un{e}}{}_{\ov{ef}}F^{\un{f}\ov{fe}}\colon 1\times(-24)$;\allowbreak\ 
$F_{\un{abc}}F^{\un{b}}{}_{\ov{ab}}F^{\ov{b}}{}_{\un{d}}{}^{\un{c}}F^{\ov{a}}{}_{\un{e}}{}^{\un{a}}F^{\un{d}}{}_{\ov{cd}}F_{\un{f}}{}^{\ov{d}}{}_{\ov{e}}F^{\un{e}\ov{e}}{}_{\ov{f}}F^{\un{f}\ov{fc}}\colon -12\times(-12)$;\allowbreak\ 
$F_{\un{abc}}F^{\un{b}}{}_{\ov{ab}}F^{\ov{b}}{}_{\un{d}}{}^{\un{c}}F^{\ov{a}}{}_{\un{e}}{}^{\un{a}}F^{\un{d}}{}_{\ov{cd}}F_{\un{f}}{}^{\ov{d}}{}_{\ov{e}}F^{\un{f}\ov{e}}{}_{\ov{f}}F^{\un{e}\ov{fc}}\colon 12\times(-24)$;\allowbreak\ 
$F_{\un{abc}}F_{\ov{a}\un{d}}{}^{\un{b}}F^{\ov{a}}{}_{\un{e}}{}^{\un{a}}F^{\un{d}}{}_{\ov{bc}}F_{\un{f}}{}^{\ov{c}}{}_{\ov{d}}F^{\un{e}\ov{d}}{}_{\ov{e}}F^{\un{f}\ov{e}}{}_{\ov{f}}F^{\un{c}\ov{fb}}\colon 24\times6$;\allowbreak\ 
$F_{\un{abc}}F_{\ov{a}\un{d}}{}^{\un{b}}F^{\ov{a}}{}_{\un{e}}{}^{\un{a}}F^{\un{d}}{}_{\ov{bc}}F_{\un{f}}{}^{\ov{c}}{}_{\ov{d}}F^{\un{c}\ov{d}}{}_{\ov{e}}F^{\un{f}\ov{e}}{}_{\ov{f}}F^{\un{e}\ov{fb}}\colon -12\times(-6)$;\allowbreak\ 
$F_{\un{abc}}F_{\ov{a}\un{d}}{}^{\un{b}}F^{\ov{a}}{}_{\un{e}}{}^{\un{a}}F^{\un{d}}{}_{\ov{bc}}F_{\un{f}}{}^{\ov{c}}{}_{\ov{d}}F^{\un{f}\ov{d}}{}_{\ov{e}}F^{\un{c}\ov{e}}{}_{\ov{f}}F^{\un{e}\ov{fb}}\colon 24\times(-12)$;\allowbreak\ 
$F_{\un{abc}}F_{\ov{a}\un{d}}{}^{\un{b}}F^{\ov{a}}{}_{\un{e}}{}^{\un{a}}F^{\un{d}}{}_{\ov{bc}}F^{\un{c}\ov{c}}{}_{\ov{d}}F^{\un{e}\ov{d}}{}_{\ov{e}}F_{\un{f}}{}^{\ov{e}}{}_{\ov{f}}F^{\un{f}\ov{fb}}\colon 12\times(-12)$;\allowbreak\ 
$F_{\un{abc}}F^{\un{b}}{}_{\ov{ab}}F_{\un{d}}{}^{\ov{b}}{}_{\ov{c}}F^{\un{c}\ov{c}}{}_{\ov{d}}F^{\ov{d}}{}_{\un{e}}{}^{\un{d}}F^{\ov{a}}{}_{\un{f}}{}^{\un{a}}F^{\un{e}}{}_{\ov{ef}}F^{\un{f}\ov{fe}}\colon -8\times(-12)$;\allowbreak\ 
$F_{\un{abc}}F^{\un{b}}{}_{\ov{ab}}F_{\un{d}}{}^{\ov{b}}{}_{\ov{c}}F^{\ov{c}}{}_{\un{e}}{}^{\un{c}}F_{\ov{d}\un{f}}{}^{\un{d}}F^{\un{a}\ov{da}}F^{\un{e}}{}_{\ov{ef}}F^{\un{f}\ov{fe}}\colon -8\times(-12)$;\allowbreak\ 
$F_{\un{abc}}F^{\un{b}}{}_{\ov{ab}}F_{\un{d}}{}^{\ov{b}}{}_{\ov{c}}F^{\ov{c}}{}_{\un{e}}{}^{\un{c}}F^{\ov{a}}{}_{\un{f}}{}^{\un{a}}F^{\un{e}}{}_{\ov{de}}F^{\un{f}\ov{e}}{}_{\ov{f}}F^{\un{d}\ov{fd}}\colon 16\times6$;\allowbreak\ 
$F_{\un{abc}}F^{\un{b}}{}_{\ov{ab}}F^{\ov{b}}{}_{\un{de}}F_{\ov{c}\un{f}}{}^{\un{e}}F^{\un{a}\ov{ca}}F^{\un{d}}{}_{\ov{de}}F^{\un{f}\ov{e}}{}_{\ov{f}}F^{\un{c}\ov{fd}}\colon 8\times6$;\allowbreak\ 
$F_{\un{abc}}F^{\un{b}}{}_{\ov{ab}}F^{\ov{b}}{}_{\un{de}}F^{\ov{a}}{}_{\un{f}}{}^{\un{a}}F^{\un{d}}{}_{\ov{cd}}F^{\un{e}\ov{d}}{}_{\ov{e}}F^{\un{f}\ov{e}}{}_{\ov{f}}F^{\un{c}\ov{fc}}\colon -16\times6$;\allowbreak\ 
$F_{\un{abc}}F_{\ov{a}\un{d}}{}^{\un{b}}F_{\un{e}}{}^{\ov{a}}{}_{\ov{b}}F^{\un{c}\ov{b}}{}_{\ov{c}}F^{\un{e}\ov{c}}{}_{\ov{d}}F^{\ov{d}}{}_{\un{f}}{}^{\un{a}}F^{\un{d}}{}_{\ov{ef}}F^{\un{f}\ov{fe}}\colon -4\times(-12)$;\allowbreak\ 
$F_{\un{abc}}F_{\ov{a}\un{d}}{}^{\un{b}}F_{\un{e}}{}^{\ov{a}}{}_{\ov{b}}F^{\un{c}\ov{b}}{}_{\ov{c}}F^{\ov{c}}{}_{\un{f}}{}^{\un{e}}F^{\un{d}}{}_{\ov{de}}F^{\un{a}\ov{e}}{}_{\ov{f}}F^{\un{f}\ov{fd}}\colon 16\times6$;\allowbreak\ 
$F_{\un{abc}}F_{\ov{a}\un{d}}{}^{\un{b}}F_{\un{e}}{}^{\ov{a}}{}_{\ov{b}}F^{\ov{b}}{}_{\un{f}}{}^{\un{c}}F^{\un{d}}{}_{\ov{cd}}F^{\un{a}\ov{d}}{}_{\ov{e}}F^{\un{f}\ov{e}}{}_{\ov{f}}F^{\un{e}\ov{fc}}\colon 16\times24$;\allowbreak\ 
$F_{\un{abc}}F_{\ov{a}\un{d}}{}^{\un{b}}F_{\un{e}}{}^{\ov{a}}{}_{\ov{b}}F^{\ov{b}}{}_{\un{f}}{}^{\un{c}}F^{\un{d}}{}_{\ov{cd}}F^{\un{a}\ov{d}}{}_{\ov{e}}F^{\un{e}\ov{e}}{}_{\ov{f}}F^{\un{f}\ov{fc}}\colon -16\times18$;\allowbreak\ 
$F_{\un{abc}}F_{\ov{a}\un{de}}F^{\un{c}\ov{a}}{}_{\ov{b}}F^{\ov{b}}{}_{\un{f}}{}^{\un{e}}F^{\un{b}}{}_{\ov{cd}}F^{\un{a}\ov{d}}{}_{\ov{e}}F^{\un{f}\ov{e}}{}_{\ov{f}}F^{\un{d}\ov{fc}}\colon -12\times(-6)$;\allowbreak\ 
$F_{\un{abc}}F^{\un{b}}{}_{\ov{ab}}F_{\un{d}}{}^{\ov{b}}{}_{\ov{c}}F^{\un{d}\ov{c}}{}_{\ov{d}}F^{\ov{d}}{}_{\un{e}}{}^{\un{a}}F^{\ov{a}}{}_{\un{f}}{}^{\un{c}}F^{\un{e}}{}_{\ov{ef}}F^{\un{f}\ov{fe}}\colon -8\times24$;\allowbreak\ 
$F_{\un{abc}}F^{\un{b}}{}_{\ov{ab}}F_{\un{d}}{}^{\ov{b}}{}_{\ov{c}}F^{\ov{c}}{}_{\un{e}}{}^{\un{d}}F_{\ov{d}\un{f}}{}^{\un{a}}F^{\un{c}\ov{da}}F^{\un{e}}{}_{\ov{ef}}F^{\un{f}\ov{fe}}\colon -8\times24$;\allowbreak\ 
$F_{\un{abc}}F^{\un{b}}{}_{\ov{ab}}F_{\un{d}}{}^{\ov{b}}{}_{\ov{c}}F^{\ov{c}}{}_{\un{e}}{}^{\un{d}}F^{\ov{a}}{}_{\un{f}}{}^{\un{c}}F^{\un{e}}{}_{\ov{de}}F^{\un{f}\ov{e}}{}_{\ov{f}}F^{\un{a}\ov{fd}}\colon 16\times(-12)$;\allowbreak\ 
$F_{\un{abc}}F^{\un{b}}{}_{\ov{ab}}F^{\ov{b}}{}_{\un{de}}F_{\ov{c}\un{f}}{}^{\un{e}}F^{\un{a}\ov{c}}{}_{\ov{d}}F^{\un{c}\ov{da}}F^{\un{d}}{}_{\ov{ef}}F^{\un{f}\ov{fe}}\colon -4\times24$;\allowbreak\ 
$F_{\un{abc}}F^{\un{b}}{}_{\ov{ab}}F^{\ov{b}}{}_{\un{de}}F_{\ov{c}\un{f}}{}^{\un{a}}F^{\un{c}\ov{ca}}F^{\un{d}}{}_{\ov{de}}F^{\un{f}\ov{e}}{}_{\ov{f}}F^{\un{e}\ov{fd}}\colon 16\times(-12)$;\allowbreak\ 
$F_{\un{abc}}F_{\ov{a}\un{d}}{}^{\un{b}}F_{\un{e}}{}^{\ov{a}}{}_{\ov{b}}F^{\un{e}\ov{b}}{}_{\ov{c}}F^{\ov{c}}{}_{\un{f}}{}^{\un{a}}F^{\un{d}}{}_{\ov{de}}F^{\un{c}\ov{e}}{}_{\ov{f}}F^{\un{f}\ov{fd}}\colon 8\times(-12)$;\allowbreak\ 
$F_{\un{abc}}F_{\ov{a}\un{d}}{}^{\un{b}}F_{\un{e}}{}^{\ov{a}}{}_{\ov{b}}F^{\ov{b}}{}_{\un{f}}{}^{\un{e}}F^{\un{d}}{}_{\ov{cd}}F^{\un{c}\ov{d}}{}_{\ov{e}}F^{\un{a}\ov{e}}{}_{\ov{f}}F^{\un{f}\ov{fc}}\colon -24\times12$;\allowbreak\ 
$F_{\un{a}\ov{ab}}F^{\un{a}\ov{b}}{}_{\ov{c}}F^{\ov{c}}{}_{\un{bc}}F^{\ov{a}}{}_{\un{d}}{}^{\un{c}}F^{\un{d}}{}_{\un{ef}}F^{\un{b}}{}_{\ov{de}}F^{\un{f}\ov{e}}{}_{\ov{f}}F^{\un{e}\ov{fd}}\colon -2\times24$;\allowbreak\ 
$F_{\un{a}\ov{ab}}F^{\ov{b}}{}_{\un{b}}{}^{\un{a}}F_{\ov{c}\un{cd}}F^{\un{d}\ov{ca}}F^{\un{c}}{}_{\un{ef}}F^{\un{b}}{}_{\ov{de}}F^{\un{f}\ov{e}}{}_{\ov{f}}F^{\un{e}\ov{fd}}\colon -2\times24$;\allowbreak\ 
$F_{\un{a}\ov{ab}}F^{\ov{b}}{}_{\un{b}}{}^{\un{a}}F^{\ov{a}}{}_{\un{cd}}F^{\un{b}}{}_{\un{ef}}F^{\un{e}}{}_{\ov{cd}}F^{\un{d}\ov{d}}{}_{\ov{e}}F^{\un{c}\ov{e}}{}_{\ov{f}}F^{\un{f}\ov{fc}}\colon -4\times12$;\allowbreak\ 
$F_{\un{a}\ov{ab}}F_{\un{b}}{}^{\ov{b}}{}_{\ov{c}}F^{\ov{c}}{}_{\un{c}}{}^{\un{a}}F^{\ov{a}}{}_{\un{d}}{}^{\un{b}}F^{\un{d}}{}_{\un{ef}}F^{\un{c}}{}_{\ov{de}}F^{\un{f}\ov{e}}{}_{\ov{f}}F^{\un{e}\ov{fd}}\colon 4\times12$;\allowbreak\ 
$F_{\un{a}\ov{ab}}F^{\ov{b}}{}_{\un{bc}}F^{\ov{a}}{}_{\un{d}}{}^{\un{c}}F^{\un{d}}{}_{\un{ef}}F^{\un{b}}{}_{\ov{cd}}F^{\un{a}\ov{d}}{}_{\ov{e}}F^{\un{f}\ov{e}}{}_{\ov{f}}F^{\un{e}\ov{fc}}\colon 8\times6$.
\end{flushleft}
\paragraph*{$p^{4}q^{2}r^{2}$ (13 terms, sum $-540$).}\nopagebreak
\begin{flushleft}\footnotesize\setlength{\baselineskip}{14pt}
$F_{\un{a}\ov{a}\un{b}}F^{\un{a}\ov{a}}{}_{\un{c}}F^{\un{b}}{}_{\un{de}}F^{\un{c}}{}_{\un{fg}}F^{\un{d}}{}_{\ov{bc}}F^{\un{g}\ov{cb}}F^{\un{e}}{}_{\ov{de}}F^{\un{f}\ov{ed}}\colon -\tfrac{1}{4}\times48$;\allowbreak\ 
$F_{\un{abc}}F_{\ov{a}\un{d}}{}^{\un{b}}F^{\un{c}}{}_{\un{ef}}F^{\ov{a}}{}_{\un{g}}{}^{\un{a}}F^{\un{d}}{}_{\ov{bc}}F^{\un{e}\ov{cb}}F^{\un{f}}{}_{\ov{de}}F^{\un{g}\ov{ed}}\colon -1\times24$;\allowbreak\ 
$F_{\un{abc}}F^{\un{a}}{}_{\un{de}}F^{\un{b}}{}_{\ov{ab}}F^{\un{d}\ov{ba}}F_{\ov{c}\un{f}}{}^{\un{c}}F^{\ov{c}}{}_{\un{g}}{}^{\un{e}}F^{\un{f}}{}_{\ov{de}}F^{\un{g}\ov{ed}}\colon \tfrac{1}{2}\times(-48)$;\allowbreak\ 
$F_{\un{a}\ov{a}\un{b}}F^{\un{a}\ov{a}}{}_{\un{c}}F^{\un{c}}{}_{\un{de}}F^{\un{d}}{}_{\un{fg}}F^{\un{b}}{}_{\ov{bc}}F^{\un{g}\ov{c}}{}_{\ov{d}}F^{\un{f}\ov{d}}{}_{\ov{e}}F^{\un{e}\ov{eb}}\colon 4\times(-12)$;\allowbreak\ 
$F_{\un{a}\ov{a}\un{b}}F^{\un{a}\ov{a}}{}_{\un{c}}F^{\un{c}}{}_{\un{de}}F^{\un{b}}{}_{\un{fg}}F^{\un{f}}{}_{\ov{bc}}F^{\un{d}\ov{c}}{}_{\ov{d}}F^{\un{e}\ov{d}}{}_{\ov{e}}F^{\un{g}\ov{eb}}\colon 2\times(-12)$;\allowbreak\ 
$F_{\un{abc}}F^{\un{b}}{}_{\ov{ab}}F^{\ov{b}}{}_{\un{d}}{}^{\un{c}}F^{\ov{a}}{}_{\un{e}}{}^{\un{a}}F^{\un{e}}{}_{\un{fg}}F^{\un{d}}{}_{\ov{cd}}F^{\un{g}\ov{d}}{}_{\ov{e}}F^{\un{f}\ov{ec}}\colon 4\times(-12)$;\allowbreak\ 
$F_{\un{abc}}F_{\ov{a}\un{d}}{}^{\un{b}}F^{\ov{a}}{}_{\un{e}}{}^{\un{a}}F^{\un{c}}{}_{\un{fg}}F^{\un{d}}{}_{\ov{bc}}F^{\un{g}\ov{c}}{}_{\ov{d}}F^{\un{f}\ov{d}}{}_{\ov{e}}F^{\un{e}\ov{eb}}\colon 12\times(-6)$;\allowbreak\ 
$F_{\un{abc}}F_{\ov{a}\un{d}}{}^{\un{b}}F^{\ov{a}}{}_{\un{e}}{}^{\un{a}}F^{\un{e}}{}_{\un{fg}}F^{\un{d}}{}_{\ov{bc}}F^{\un{c}\ov{c}}{}_{\ov{d}}F^{\un{g}\ov{d}}{}_{\ov{e}}F^{\un{f}\ov{eb}}\colon 8\times(-6)$;\allowbreak\ 
$F_{\un{abc}}F^{\un{a}}{}_{\un{de}}F^{\un{b}}{}_{\ov{ab}}F^{\un{e}\ov{b}}{}_{\ov{c}}F^{\ov{c}}{}_{\un{f}}{}^{\un{d}}F^{\ov{a}}{}_{\un{g}}{}^{\un{c}}F^{\un{f}}{}_{\ov{de}}F^{\un{g}\ov{ed}}\colon -4\times12$;\allowbreak\ 
$F_{\un{abc}}F^{\un{a}}{}_{\un{de}}F^{\un{b}}{}_{\ov{ab}}F^{\ov{b}}{}_{\un{f}}{}^{\un{e}}F_{\ov{c}\un{g}}{}^{\un{d}}F^{\un{c}\ov{ca}}F^{\un{f}}{}_{\ov{de}}F^{\un{g}\ov{ed}}\colon -4\times12$;\allowbreak\ 
$F_{\un{abc}}F^{\un{a}}{}_{\un{de}}F^{\un{b}}{}_{\ov{ab}}F^{\ov{b}}{}_{\un{f}}{}^{\un{e}}F^{\ov{a}}{}_{\un{g}}{}^{\un{c}}F^{\un{f}}{}_{\ov{cd}}F^{\un{g}\ov{d}}{}_{\ov{e}}F^{\un{d}\ov{ec}}\colon 16\times(-6)$;\allowbreak\ 
$F_{\un{abc}}F^{\un{a}}{}_{\un{de}}F_{\ov{a}\un{f}}{}^{\un{b}}F^{\ov{a}}{}_{\un{g}}{}^{\un{e}}F^{\un{f}}{}_{\ov{bc}}F^{\un{c}\ov{c}}{}_{\ov{d}}F^{\un{g}\ov{d}}{}_{\ov{e}}F^{\un{d}\ov{eb}}\colon 8\times18$;\allowbreak\ 
$F_{\un{abc}}F^{\un{a}}{}_{\un{de}}F_{\ov{a}\un{f}}{}^{\un{b}}F^{\ov{a}}{}_{\un{g}}{}^{\un{e}}F^{\un{f}}{}_{\ov{bc}}F^{\un{c}\ov{c}}{}_{\ov{d}}F^{\un{d}\ov{d}}{}_{\ov{e}}F^{\un{g}\ov{eb}}\colon -8\times24$.
\end{flushleft}
\paragraph*{$p^{4}q^{4}$ (29 terms, sum $-924$).}\nopagebreak
\begin{flushleft}\footnotesize\setlength{\baselineskip}{14pt}
$F_{\un{a}\ov{a}\un{b}}F^{\un{a}\ov{a}}{}_{\un{c}}F_{\ov{b}\un{d}}{}^{\un{b}}F^{\ov{b}}{}_{\un{ef}}F^{\un{d}}{}_{\ov{cd}}F^{\un{e}\ov{dc}}F^{\un{c}}{}_{\ov{ef}}F^{\un{f}\ov{fe}}\colon -1\times48$;\allowbreak\ 
$F_{\ov{a}\un{ab}}F_{\ov{b}\un{c}}{}^{\un{b}}F^{\ov{b}}{}_{\un{de}}F^{\ov{a}}{}_{\un{f}}{}^{\un{e}}F^{\un{a}}{}_{\ov{cd}}F^{\un{c}\ov{dc}}F^{\un{d}}{}_{\ov{ef}}F^{\un{f}\ov{fe}}\colon -\tfrac{1}{4}\times48$;\allowbreak\ 
$F_{\ov{a}\un{ab}}F^{\ov{a}}{}_{\un{c}}{}^{\un{b}}F_{\ov{b}\un{de}}F^{\ov{b}}{}_{\un{f}}{}^{\un{e}}F^{\un{a}}{}_{\ov{cd}}F^{\un{f}\ov{dc}}F^{\un{c}}{}_{\ov{ef}}F^{\un{d}\ov{fe}}\colon -\tfrac{1}{4}\times48$;\allowbreak\ 
$F_{\ov{a}\un{ab}}F_{\ov{b}\un{cd}}F^{\ov{b}}{}_{\un{e}}{}^{\un{b}}F^{\ov{a}}{}_{\un{f}}{}^{\un{d}}F^{\un{a}}{}_{\ov{cd}}F^{\un{c}\ov{dc}}F^{\un{e}}{}_{\ov{ef}}F^{\un{f}\ov{fe}}\colon \tfrac{1}{2}\times24$;\allowbreak\ 
$F_{\un{a}\ov{a}\un{b}}F_{\un{c}}{}^{\ov{a}}{}_{\un{d}}F^{\un{b}}{}_{\ov{bc}}F^{\un{d}\ov{cb}}F_{\ov{d}\un{e}}{}^{\un{a}}F^{\ov{d}}{}_{\un{f}}{}^{\un{c}}F^{\un{e}}{}_{\ov{ef}}F^{\un{f}\ov{fe}}\colon -\tfrac{1}{2}\times48$;\allowbreak\ 
$F_{\un{a}\ov{a}\un{b}}F^{\un{a}\ov{a}}{}_{\un{c}}F_{\ov{b}\un{d}}{}^{\un{b}}F^{\ov{b}}{}_{\un{e}}{}^{\un{c}}F^{\un{d}}{}_{\ov{cd}}F_{\un{f}}{}^{\ov{dc}}F^{\un{e}}{}_{\ov{ef}}F^{\un{f}\ov{fe}}\colon -\tfrac{1}{2}\times48$;\allowbreak\ 
$F_{\un{a}\ov{a}\un{b}}F^{\un{a}\ov{a}}{}_{\un{c}}F_{\ov{b}\un{d}}{}^{\un{b}}F^{\ov{b}}{}_{\un{e}}{}^{\un{c}}F^{\un{d}}{}_{\ov{cd}}F_{\un{f}}{}^{\ov{d}}{}_{\ov{e}}F^{\un{e}\ov{e}}{}_{\ov{f}}F^{\un{f}\ov{fc}}\colon 6\times24$;\allowbreak\ 
$F_{\un{a}\ov{a}\un{b}}F^{\un{a}\ov{a}}{}_{\un{c}}F_{\ov{b}\un{d}}{}^{\un{b}}F^{\ov{b}}{}_{\un{e}}{}^{\un{c}}F^{\un{d}}{}_{\ov{cd}}F_{\un{f}}{}^{\ov{d}}{}_{\ov{e}}F^{\un{f}\ov{e}}{}_{\ov{f}}F^{\un{e}\ov{fc}}\colon -6\times48$;\allowbreak\ 
$F_{\un{a}\ov{a}\un{b}}F^{\un{a}\ov{a}}{}_{\un{c}}F^{\un{b}}{}_{\ov{bc}}F_{\un{d}}{}^{\ov{c}}{}_{\ov{d}}F^{\ov{d}}{}_{\un{e}}{}^{\un{c}}F^{\ov{b}}{}_{\un{f}}{}^{\un{d}}F^{\un{e}}{}_{\ov{ef}}F^{\un{f}\ov{fe}}\colon 8\times24$;\allowbreak\ 
$F_{\un{a}\ov{a}\un{b}}F^{\un{a}\ov{a}}{}_{\un{c}}F^{\un{b}}{}_{\ov{bc}}F^{\ov{c}}{}_{\un{de}}F^{\ov{b}}{}_{\un{f}}{}^{\un{e}}F^{\un{d}}{}_{\ov{de}}F^{\un{f}\ov{e}}{}_{\ov{f}}F^{\un{c}\ov{fd}}\colon -8\times(-12)$;\allowbreak\ 
$F_{\un{a}\ov{a}\un{b}}F^{\un{a}\ov{a}}{}_{\un{c}}F_{\ov{b}\un{d}}{}^{\un{b}}F_{\ov{c}\un{e}}{}^{\un{c}}F_{\un{f}}{}^{\ov{cb}}F^{\un{d}}{}_{\ov{de}}F^{\un{e}\ov{e}}{}_{\ov{f}}F^{\un{f}\ov{fd}}\colon -8\times(-12)$;\allowbreak\ 
$F_{\un{a}\ov{a}\un{b}}F^{\un{a}\ov{a}}{}_{\un{c}}F^{\un{b}}{}_{\ov{bc}}F_{\un{d}}{}^{\ov{c}}{}_{\ov{d}}F^{\ov{d}}{}_{\un{e}}{}^{\un{d}}F^{\ov{b}}{}_{\un{f}}{}^{\un{c}}F^{\un{e}}{}_{\ov{ef}}F^{\un{f}\ov{fe}}\colon -4\times48$;\allowbreak\ 
$F_{\un{a}\ov{a}\un{b}}F^{\un{a}\ov{a}}{}_{\un{c}}F^{\un{b}}{}_{\ov{bc}}F^{\ov{c}}{}_{\un{de}}F_{\ov{d}\un{f}}{}^{\un{e}}F^{\un{c}\ov{db}}F^{\un{d}}{}_{\ov{ef}}F^{\un{f}\ov{fe}}\colon -2\times48$;\allowbreak\ 
$F_{\un{a}\ov{a}\un{b}}F^{\un{a}\ov{a}}{}_{\un{c}}F^{\un{b}}{}_{\ov{bc}}F^{\ov{c}}{}_{\un{de}}F^{\ov{b}}{}_{\un{f}}{}^{\un{c}}F^{\un{d}}{}_{\ov{de}}F^{\un{f}\ov{e}}{}_{\ov{f}}F^{\un{e}\ov{fd}}\colon 8\times(-24)$;\allowbreak\ 
$F_{\un{a}\ov{a}\un{b}}F^{\un{a}\ov{a}}{}_{\un{c}}F_{\ov{b}\un{d}}{}^{\un{b}}F_{\un{e}}{}^{\ov{b}}{}_{\ov{c}}F^{\un{e}\ov{c}}{}_{\ov{d}}F^{\ov{d}}{}_{\un{f}}{}^{\un{c}}F^{\un{d}}{}_{\ov{ef}}F^{\un{f}\ov{fe}}\colon -2\times48$;\allowbreak\ 
$F_{\un{a}\ov{a}\un{b}}F^{\un{a}\ov{a}}{}_{\un{c}}F_{\ov{b}\un{d}}{}^{\un{b}}F_{\un{e}}{}^{\ov{b}}{}_{\ov{c}}F^{\ov{c}}{}_{\un{f}}{}^{\un{e}}F^{\un{d}}{}_{\ov{de}}F^{\un{c}\ov{e}}{}_{\ov{f}}F^{\un{f}\ov{fd}}\colon 8\times(-24)$;\allowbreak\ 
$F_{\un{a}\ov{a}\un{b}}F^{\un{a}\ov{a}}{}_{\un{c}}F_{\ov{b}\un{de}}F^{\ov{b}}{}_{\un{f}}{}^{\un{e}}F^{\un{b}}{}_{\ov{cd}}F^{\un{f}\ov{d}}{}_{\ov{e}}F^{\un{c}\ov{e}}{}_{\ov{f}}F^{\un{d}\ov{fc}}\colon 4\times24$;\allowbreak\ 
$F_{\un{a}\ov{a}\un{b}}F^{\un{a}\ov{a}}{}_{\un{c}}F_{\ov{b}\un{de}}F^{\ov{b}}{}_{\un{f}}{}^{\un{e}}F^{\un{b}}{}_{\ov{cd}}F^{\un{c}\ov{d}}{}_{\ov{e}}F^{\un{f}\ov{e}}{}_{\ov{f}}F^{\un{d}\ov{fc}}\colon -4\times48$;\allowbreak\ 
$F_{\un{a}\ov{ab}}F^{\un{a}\ov{b}}{}_{\ov{c}}F^{\ov{c}}{}_{\un{bc}}F^{\ov{a}}{}_{\un{d}}{}^{\un{c}}F_{\ov{d}\un{e}}{}^{\un{b}}F^{\ov{d}}{}_{\un{f}}{}^{\un{d}}F^{\un{e}}{}_{\ov{ef}}F^{\un{f}\ov{fe}}\colon -1\times48$;\allowbreak\ 
$F_{\un{a}\ov{ab}}F^{\ov{b}}{}_{\un{b}}{}^{\un{a}}F_{\ov{c}\un{cd}}F^{\un{d}\ov{ca}}F_{\ov{d}\un{e}}{}^{\un{b}}F^{\ov{d}}{}_{\un{f}}{}^{\un{c}}F^{\un{e}}{}_{\ov{ef}}F^{\un{f}\ov{fe}}\colon -1\times48$;\allowbreak\ 
$F_{\un{a}\ov{ab}}F^{\ov{b}}{}_{\un{b}}{}^{\un{a}}F^{\ov{a}}{}_{\un{cd}}F^{\un{b}}{}_{\ov{cd}}F^{\ov{d}}{}_{\un{e}}{}^{\un{c}}F^{\ov{c}}{}_{\un{f}}{}^{\un{d}}F^{\un{e}}{}_{\ov{ef}}F^{\un{f}\ov{fe}}\colon 2\times(-24)$;\allowbreak\ 
$F_{\un{a}\ov{ab}}F^{\ov{b}}{}_{\un{b}}{}^{\un{a}}F^{\ov{a}}{}_{\un{cd}}F_{\ov{c}\un{e}}{}^{\un{b}}F_{\ov{d}\un{f}}{}^{\un{c}}F^{\un{d}\ov{dc}}F^{\un{e}}{}_{\ov{ef}}F^{\un{f}\ov{fe}}\colon 4\times(-24)$;\allowbreak\ 
$F_{\un{a}\ov{ab}}F^{\ov{b}}{}_{\un{b}}{}^{\un{a}}F^{\ov{a}}{}_{\un{cd}}F_{\ov{c}\un{e}}{}^{\un{b}}F^{\ov{c}}{}_{\un{f}}{}^{\un{d}}F^{\un{e}}{}_{\ov{de}}F^{\un{f}\ov{e}}{}_{\ov{f}}F^{\un{c}\ov{fd}}\colon -8\times12$;\allowbreak\ 
$F_{\un{a}\ov{ab}}F^{\ov{b}}{}_{\un{b}}{}^{\un{a}}F^{\ov{a}}{}_{\un{cd}}F_{\ov{c}\un{e}}{}^{\un{c}}F^{\ov{c}}{}_{\un{f}}{}^{\un{d}}F^{\un{b}}{}_{\ov{de}}F^{\un{f}\ov{e}}{}_{\ov{f}}F^{\un{e}\ov{fd}}\colon -4\times12$;\allowbreak\ 
$F_{\un{a}\ov{ab}}F_{\un{b}}{}^{\ov{b}}{}_{\ov{c}}F^{\ov{c}}{}_{\un{c}}{}^{\un{a}}F^{\ov{a}}{}_{\un{d}}{}^{\un{b}}F_{\ov{d}\un{e}}{}^{\un{c}}F^{\ov{d}}{}_{\un{f}}{}^{\un{d}}F^{\un{e}}{}_{\ov{ef}}F^{\un{f}\ov{fe}}\colon 2\times24$;\allowbreak\ 
$F_{\un{a}\ov{ab}}F^{\ov{b}}{}_{\un{bc}}F^{\ov{a}}{}_{\un{d}}{}^{\un{c}}F^{\un{b}}{}_{\ov{cd}}F^{\ov{d}}{}_{\un{e}}{}^{\un{d}}F^{\ov{c}}{}_{\un{f}}{}^{\un{a}}F^{\un{e}}{}_{\ov{ef}}F^{\un{f}\ov{fe}}\colon -4\times(-12)$;\allowbreak\ 
$F_{\un{a}\ov{ab}}F^{\ov{b}}{}_{\un{bc}}F^{\ov{a}}{}_{\un{d}}{}^{\un{c}}F_{\ov{c}\un{e}}{}^{\un{b}}F_{\ov{d}\un{f}}{}^{\un{d}}F^{\un{a}\ov{dc}}F^{\un{e}}{}_{\ov{ef}}F^{\un{f}\ov{fe}}\colon -2\times(-12)$;\allowbreak\ 
$F_{\un{a}\ov{ab}}F^{\ov{b}}{}_{\un{bc}}F^{\ov{a}}{}_{\un{d}}{}^{\un{c}}F_{\ov{c}\un{e}}{}^{\un{b}}F^{\ov{c}}{}_{\un{f}}{}^{\un{a}}F^{\un{e}}{}_{\ov{de}}F^{\un{f}\ov{e}}{}_{\ov{f}}F^{\un{d}\ov{fd}}\colon 8\times6$;\allowbreak\ 
$F_{\un{a}\ov{ab}}F^{\ov{b}}{}_{\un{bc}}F^{\ov{a}}{}_{\un{d}}{}^{\un{c}}F_{\ov{c}\un{e}}{}^{\un{b}}F^{\ov{c}}{}_{\un{f}}{}^{\un{d}}F^{\un{e}}{}_{\ov{de}}F^{\un{a}\ov{e}}{}_{\ov{f}}F^{\un{f}\ov{fd}}\colon 4\times6$.
\end{flushleft}
\paragraph*{$p^{3}q^{4}r$ (10 terms, sum $-384$).}\nopagebreak
\begin{flushleft}\footnotesize\setlength{\baselineskip}{14pt}
$F_{\un{a}\ov{a}\un{b}}F^{\un{a}\ov{a}}{}_{\un{c}}F_{\ov{b}\un{d}}{}^{\un{b}}F^{\ov{b}}{}_{\un{e}}{}^{\un{c}}F^{\un{e}}{}_{\un{fg}}F^{\un{d}}{}_{\ov{cd}}F^{\un{g}\ov{d}}{}_{\ov{e}}F^{\un{f}\ov{ec}}\colon -2\times24$;\allowbreak\ 
$F_{\un{a}\ov{a}\un{b}}F^{\un{a}\ov{a}}{}_{\un{c}}F^{\un{c}}{}_{\un{de}}F^{\un{b}}{}_{\ov{bc}}F^{\ov{c}}{}_{\un{f}}{}^{\un{e}}F^{\ov{b}}{}_{\un{g}}{}^{\un{d}}F^{\un{f}}{}_{\ov{de}}F^{\un{g}\ov{ed}}\colon -1\times24$;\allowbreak\ 
$F_{\un{a}\ov{a}\un{b}}F^{\un{a}\ov{a}}{}_{\un{c}}F^{\un{c}}{}_{\un{de}}F_{\ov{b}\un{f}}{}^{\un{b}}F_{\ov{c}\un{g}}{}^{\un{e}}F^{\un{d}\ov{cb}}F^{\un{f}}{}_{\ov{de}}F^{\un{g}\ov{ed}}\colon -2\times24$;\allowbreak\ 
$F_{\un{a}\ov{a}\un{b}}F^{\un{a}\ov{a}}{}_{\un{c}}F^{\un{c}}{}_{\un{de}}F_{\ov{b}\un{f}}{}^{\un{b}}F^{\ov{b}}{}_{\un{g}}{}^{\un{d}}F^{\un{f}}{}_{\ov{cd}}F^{\un{g}\ov{d}}{}_{\ov{e}}F^{\un{e}\ov{ec}}\colon 4\times(-12)$;\allowbreak\ 
$F_{\un{a}\ov{a}\un{b}}F^{\un{a}\ov{a}}{}_{\un{c}}F^{\un{c}}{}_{\un{de}}F_{\ov{b}\un{f}}{}^{\un{e}}F^{\ov{b}}{}_{\un{g}}{}^{\un{d}}F^{\un{b}}{}_{\ov{cd}}F^{\un{g}\ov{d}}{}_{\ov{e}}F^{\un{f}\ov{ec}}\colon 2\times(-12)$;\allowbreak\ 
$F_{\un{abc}}F^{\un{b}}{}_{\ov{ab}}F^{\ov{b}}{}_{\un{d}}{}^{\un{c}}F^{\ov{a}}{}_{\un{e}}{}^{\un{a}}F_{\ov{c}\un{f}}{}^{\un{d}}F^{\ov{c}}{}_{\un{g}}{}^{\un{e}}F^{\un{f}}{}_{\ov{de}}F^{\un{g}\ov{ed}}\colon 2\times(-24)$;\allowbreak\ 
$F_{\un{abc}}F_{\ov{a}\un{d}}{}^{\un{b}}F^{\ov{a}}{}_{\un{e}}{}^{\un{a}}F^{\un{d}}{}_{\ov{bc}}F^{\ov{c}}{}_{\un{f}}{}^{\un{e}}F^{\ov{b}}{}_{\un{g}}{}^{\un{c}}F^{\un{f}}{}_{\ov{de}}F^{\un{g}\ov{ed}}\colon -4\times12$;\allowbreak\ 
$F_{\un{abc}}F_{\ov{a}\un{d}}{}^{\un{b}}F^{\ov{a}}{}_{\un{e}}{}^{\un{a}}F_{\ov{b}\un{f}}{}^{\un{d}}F_{\ov{c}\un{g}}{}^{\un{e}}F^{\un{c}\ov{cb}}F^{\un{f}}{}_{\ov{de}}F^{\un{g}\ov{ed}}\colon -2\times12$;\allowbreak\ 
$F_{\un{abc}}F_{\ov{a}\un{d}}{}^{\un{b}}F^{\ov{a}}{}_{\un{e}}{}^{\un{a}}F_{\ov{b}\un{f}}{}^{\un{d}}F^{\ov{b}}{}_{\un{g}}{}^{\un{c}}F^{\un{f}}{}_{\ov{cd}}F^{\un{g}\ov{d}}{}_{\ov{e}}F^{\un{e}\ov{ec}}\colon 8\times(-6)$;\allowbreak\ 
$F_{\un{abc}}F_{\ov{a}\un{d}}{}^{\un{b}}F^{\ov{a}}{}_{\un{e}}{}^{\un{a}}F_{\ov{b}\un{f}}{}^{\un{d}}F^{\ov{b}}{}_{\un{g}}{}^{\un{e}}F^{\un{f}}{}_{\ov{cd}}F^{\un{c}\ov{d}}{}_{\ov{e}}F^{\un{g}\ov{ec}}\colon 4\times(-6)$.
\end{flushleft}
\paragraph*{$p^{2}q^{6}$ (1 term, sum $-48$).}\nopagebreak
\begin{flushleft}\footnotesize\setlength{\baselineskip}{14pt}
$F_{\un{a}\ov{a}\un{b}}F^{\un{a}\ov{a}}{}_{\un{c}}F_{\ov{b}\un{d}}{}^{\un{b}}F^{\ov{b}}{}_{\un{e}}{}^{\un{c}}F_{\ov{c}\un{f}}{}^{\un{d}}F^{\ov{c}}{}_{\un{g}}{}^{\un{e}}F^{\un{f}}{}_{\ov{de}}F^{\un{g}\ov{ed}}\colon -1\times48$.
\end{flushleft}

\medskip\noindent\textit{The gauge field.} With the gauge field \eqref{gaugeansatz} the same terms contribute, and the only change is that each barred index runs over the sphere and the gauge directions. The fluxes are the constants \eqref{pqr}, with $h$ replaced by $\tilde h$, and \eqref{pqrG}. In each entry of the lists above, every contracted pair of barred indices is summed over its two types, with the same value of the contraction of the $\epsilon$ symbols: a flux $F_{\un a\ov b\ov c}$ contributes $p$, $\ell$ or $\hat p$ when none, one or both of its barred indices are along the gauge directions, and a flux $F_{\ov a\un b\un c}$ contributes $q$ or $\ell$. Adding the terms we obtain $V_{0}=2r^{2}-6q^{2}-6\ell^{2}$ and
\begin{align}
V_{1}={}&-6\hat p^{4}-8\hat p^{3}r-36\hat p^{2}\ell^{2}-12\hat p^{2}q^{2}-24\hat p\ell^{2}p-24\hat p\ell^{2}r\nonumber\\
&-36\ell^{4}-36\ell^{2}p^{2}-24\ell^{2}pr-24\ell^{2}q^{2}-6p^{4}-8p^{3}r\nonumber\\
&-12p^{2}q^{2}\,,\nonumber\\
V_{2}={}&-40\hat p^{6}-72\hat p^{5}r-354\hat p^{4}\ell^{2}-12\hat p^{4}p^{2}-66\hat p^{4}q^{2}-30\hat p^{4}r^{2}\nonumber\\
&-216\hat p^{3}\ell^{2}p-96\hat p^{3}\ell^{2}q-432\hat p^{3}\ell^{2}r-8\hat p^{3}p^{3}-24\hat p^{3}p^{2}r-24\hat p^{3}pq^{2}\nonumber\\
&-48\hat p^{3}q^{2}r-804\hat p^{2}\ell^{4}-300\hat p^{2}\ell^{2}p^{2}-48\hat p^{2}\ell^{2}pq-312\hat p^{2}\ell^{2}pr-336\hat p^{2}\ell^{2}q^{2}\nonumber\\
&-48\hat p^{2}\ell^{2}qr-120\hat p^{2}\ell^{2}r^{2}-12\hat p^{2}p^{4}-24\hat p^{2}p^{3}r-60\hat p^{2}p^{2}q^{2}-12\hat p^{2}p^{2}r^{2}\nonumber\\
&-24\hat p^{2}pq^{2}r-24\hat p^{2}q^{4}-720\hat p\ell^{4}p-240\hat p\ell^{4}q-576\hat p\ell^{4}r-240\hat p\ell^{2}p^{3}\nonumber\\
&-48\hat p\ell^{2}p^{2}q-336\hat p\ell^{2}p^{2}r-264\hat p\ell^{2}pq^{2}-96\hat p\ell^{2}pr^{2}-144\hat p\ell^{2}q^{2}r-360\ell^{6}\nonumber\\
&-684\ell^{4}p^{2}-240\ell^{4}pq-528\ell^{4}pr-312\ell^{4}q^{2}-96\ell^{4}qr-72\ell^{4}r^{2}\nonumber\\
&-306\ell^{2}p^{4}-96\ell^{2}p^{3}q-408\ell^{2}p^{3}r-456\ell^{2}p^{2}q^{2}-48\ell^{2}p^{2}qr-120\ell^{2}p^{2}r^{2}\nonumber\\
&-192\ell^{2}pq^{2}r-48\ell^{2}q^{4}-40p^{6}-72p^{5}r-114p^{4}q^{2}-30p^{4}r^{2}\nonumber\\
&-72p^{3}q^{2}r-24p^{2}q^{4}\,,\label{VpqrG}\\
V_{3}={}&-330\hat p^{8}-792\hat p^{7}r-4164\hat p^{6}\ell^{2}-120\hat p^{6}p^{2}-636\hat p^{6}q^{2}-604\hat p^{6}r^{2}\nonumber\\
&-2400\hat p^{5}\ell^{2}p-1776\hat p^{5}\ell^{2}q-7464\hat p^{5}\ell^{2}r-72\hat p^{5}p^{3}-288\hat p^{5}p^{2}r-336\hat p^{5}pq^{2}\nonumber\\
&-912\hat p^{5}q^{2}r-144\hat p^{5}r^{3}-15900\hat p^{4}\ell^{4}-3600\hat p^{4}\ell^{2}p^{2}-1104\hat p^{4}\ell^{2}pq-4968\hat p^{4}\ell^{2}pr\nonumber\\
&-5568\hat p^{4}\ell^{2}q^{2}-2016\hat p^{4}\ell^{2}qr-4164\hat p^{4}\ell^{2}r^{2}-108\hat p^{4}p^{4}-216\hat p^{4}p^{3}r-552\hat p^{4}p^{2}q^{2}\nonumber\\
&-216\hat p^{4}p^{2}r^{2}-480\hat p^{4}pq^{2}r-348\hat p^{4}q^{4}-300\hat p^{4}q^{2}r^{2}-16128\hat p^{3}\ell^{4}p-9072\hat p^{3}\ell^{4}q\nonumber\\
&-20352\hat p^{3}\ell^{4}r-3216\hat p^{3}\ell^{2}p^{3}-1392\hat p^{3}\ell^{2}p^{2}q-6576\hat p^{3}\ell^{2}p^{2}r-5904\hat p^{3}\ell^{2}pq^{2}-1056\hat p^{3}\ell^{2}pqr\nonumber\\
&-3192\hat p^{3}\ell^{2}pr^{2}-1008\hat p^{3}\ell^{2}q^{3}-5664\hat p^{3}\ell^{2}q^{2}r-480\hat p^{3}\ell^{2}qr^{2}-720\hat p^{3}\ell^{2}r^{3}-72\hat p^{3}p^{5}\nonumber\\
&-216\hat p^{3}p^{4}r-384\hat p^{3}p^{3}q^{2}-168\hat p^{3}p^{3}r^{2}-624\hat p^{3}p^{2}q^{2}r-48\hat p^{3}p^{2}r^{3}-264\hat p^{3}pq^{4}\nonumber\\
&-144\hat p^{3}pq^{2}r^{2}-192\hat p^{3}q^{4}r-20196\hat p^{2}\ell^{6}-19152\hat p^{2}\ell^{4}p^{2}-9888\hat p^{2}\ell^{4}pq-21984\hat p^{2}\ell^{4}pr\nonumber\\
&-12900\hat p^{2}\ell^{4}q^{2}-7392\hat p^{2}\ell^{4}qr-7572\hat p^{2}\ell^{4}r^{2}-3456\hat p^{2}\ell^{2}p^{4}-1392\hat p^{2}\ell^{2}p^{3}q-6384\hat p^{2}\ell^{2}p^{3}r\nonumber\\
&-8160\hat p^{2}\ell^{2}p^{2}q^{2}-1440\hat p^{2}\ell^{2}p^{2}qr-3768\hat p^{2}\ell^{2}p^{2}r^{2}-768\hat p^{2}\ell^{2}pq^{3}-6480\hat p^{2}\ell^{2}pq^{2}r-192\hat p^{2}\ell^{2}pqr^{2}\nonumber\\
&-624\hat p^{2}\ell^{2}pr^{3}-1776\hat p^{2}\ell^{2}q^{4}-384\hat p^{2}\ell^{2}q^{3}r-1296\hat p^{2}\ell^{2}q^{2}r^{2}-120\hat p^{2}p^{6}-288\hat p^{2}p^{5}r\nonumber\\
&-696\hat p^{2}p^{4}q^{2}-216\hat p^{2}p^{4}r^{2}-816\hat p^{2}p^{3}q^{2}r-48\hat p^{2}p^{3}r^{3}-528\hat p^{2}p^{2}q^{4}-216\hat p^{2}p^{2}q^{2}r^{2}\nonumber\\
&-192\hat p^{2}pq^{4}r-48\hat p^{2}q^{6}-20952\hat p\ell^{6}p-10080\hat p\ell^{6}q-15072\hat p\ell^{6}r-15576\hat p\ell^{4}p^{3}\nonumber\\
&-10176\hat p\ell^{4}p^{2}q-22032\hat p\ell^{4}p^{2}r-15072\hat p\ell^{4}pq^{2}-7296\hat p\ell^{4}pqr-8280\hat p\ell^{4}pr^{2}-2544\hat p\ell^{4}q^{3}\nonumber\\
&-7776\hat p\ell^{4}q^{2}r-1248\hat p\ell^{4}qr^{2}-768\hat p\ell^{4}r^{3}-2736\hat p\ell^{2}p^{5}-1104\hat p\ell^{2}p^{4}q-5448\hat p\ell^{2}p^{4}r\nonumber\\
&-6720\hat p\ell^{2}p^{3}q^{2}-1056\hat p\ell^{2}p^{3}qr-3336\hat p\ell^{2}p^{3}r^{2}-480\hat p\ell^{2}p^{2}q^{3}-6624\hat p\ell^{2}p^{2}q^{2}r-192\hat p\ell^{2}p^{2}qr^{2}\nonumber\\
&-624\hat p\ell^{2}p^{2}r^{3}-1752\hat p\ell^{2}pq^{4}-1392\hat p\ell^{2}pq^{2}r^{2}-576\hat p\ell^{2}q^{4}r-5040\ell^{8}-15300\ell^{6}p^{2}\nonumber\\
&-9504\ell^{6}pq-13008\ell^{6}pr-6336\ell^{6}q^{2}-4128\ell^{6}qr-2384\ell^{6}r^{2}-11436\ell^{4}p^{4}\nonumber\\
&-8784\ell^{4}p^{3}q-16656\ell^{4}p^{3}r-16380\ell^{4}p^{2}q^{2}-7392\ell^{4}p^{2}qr-6948\ell^{4}p^{2}r^{2}-3120\ell^{4}pq^{3}\nonumber\\
&-9456\ell^{4}pq^{2}r-1248\ell^{4}pqr^{2}-768\ell^{4}pr^{3}-1680\ell^{4}q^{4}-768\ell^{4}q^{3}r-912\ell^{4}q^{2}r^{2}\nonumber\\
&-3276\ell^{2}p^{6}-1776\ell^{2}p^{5}q-6456\ell^{2}p^{5}r-9456\ell^{2}p^{4}q^{2}-2016\ell^{2}p^{4}qr-3924\ell^{2}p^{4}r^{2}\nonumber\\
&-1296\ell^{2}p^{3}q^{3}-9168\ell^{2}p^{3}q^{2}r-480\ell^{2}p^{3}qr^{2}-720\ell^{2}p^{3}r^{3}-3192\ell^{2}p^{2}q^{4}-384\ell^{2}p^{2}q^{3}r\nonumber\\
&-1920\ell^{2}p^{2}q^{2}r^{2}-960\ell^{2}pq^{4}r-96\ell^{2}q^{6}-330p^{8}-792p^{7}r-1524p^{6}q^{2}\nonumber\\
&-604p^{6}r^{2}-1920p^{5}q^{2}r-144p^{5}r^{3}-924p^{4}q^{4}-540p^{4}q^{2}r^{2}-384p^{3}q^{4}r\nonumber\\
&-48p^{2}q^{6}\,.\nonumber
\end{align}
The potentials are even in $\ell$. For $\hat p=\ell=0$ these expressions reduce to \eqref{Vpqr}. At $q=\ell=0$, $r=-p$ and $\hat p=p$ they give $V_{k}=2^{k+1}p^{2k+2}$, their derivatives with respect to $p$, $q$ and $\hat p$ at fixed $r$ vanish, and $\partial V_{k}/\partial r=-2^{k+2}(k+1)\,p^{2k+1}$. With $r=2q-p$ this is the expansion \eqref{VexactG}.

\section{The squashed-sphere potential at first order}
\label{app:bix}

The static potential of section \ref{sec:s3action} at order $b$ on the squashed sphere, $V=V_{0}+b\,V_{1}^{\rm IX}+\dots$ with $V_{0}$ in \eqref{L0s3}, is
\begin{equation}
\begin{aligned}
V_{1}^{\rm IX}=\ &-\tfrac{13}{32}\,\frac{ a_3^{4}}{a_1^{4} a_2^{4}} +\tfrac{3}{8}\,\frac{ a_3^{2}}{a_1^{4} a_2^{2}} +\tfrac{1}{16}\,\frac{1}{a_1^{4}} +\tfrac{3}{8}\,\frac{ a_2^{2}}{a_1^{4} a_3^{2}}\\
&-\tfrac{13}{32}\,\frac{ a_2^{4}}{a_1^{4} a_3^{4}} +\tfrac{3}{8}\,\frac{ a_3^{2}}{a_1^{2} a_2^{4}} -\tfrac{3}{8}\,\frac{1}{a_1^{2} a_2^{2}} -\tfrac{3}{8}\,\frac{1}{a_1^{2} a_3^{2}}\\
&+\tfrac{3}{8}\,\frac{ a_2^{2}}{a_1^{2} a_3^{4}} +\tfrac{1}{16}\,\frac{1}{a_2^{4}} -\tfrac{3}{8}\,\frac{1}{a_2^{2} a_3^{2}} +\tfrac{1}{16}\,\frac{1}{a_3^{4}}\\
&+\tfrac{3}{8}\,\frac{ a_1^{2}}{a_2^{4} a_3^{2}} +\tfrac{3}{8}\,\frac{ a_1^{2}}{a_2^{2} a_3^{4}} -\tfrac{13}{32}\,\frac{ a_1^{4}}{a_2^{4} a_3^{4}} -\tfrac{1}{8}\,\frac{h a_3^{2}}{a_1^{4} a_2^{4}}\\
&+\tfrac{1}{8}\,\frac{h}{a_1^{4} a_2^{2}} +\tfrac{1}{8}\,\frac{h}{a_1^{4} a_3^{2}} -\tfrac{1}{8}\,\frac{h a_2^{2}}{a_1^{4} a_3^{4}} +\tfrac{1}{8}\,\frac{h}{a_1^{2} a_2^{4}}\\
&+\tfrac{1}{4}\,\frac{h}{a_1^{2} a_2^{2} a_3^{2}} +\tfrac{1}{8}\,\frac{h}{a_1^{2} a_3^{4}} +\tfrac{1}{8}\,\frac{h}{a_2^{4} a_3^{2}} +\tfrac{1}{8}\,\frac{h}{a_2^{2} a_3^{4}}\\
&-\tfrac{1}{8}\,\frac{h a_1^{2}}{a_2^{4} a_3^{4}} -\tfrac{7}{16}\,\frac{h^{2}}{a_1^{4} a_2^{4}} +\tfrac{5}{8}\,\frac{h^{2}}{a_1^{4} a_2^{2} a_3^{2}} -\tfrac{7}{16}\,\frac{h^{2}}{a_1^{4} a_3^{4}}\\
&+\tfrac{5}{8}\,\frac{h^{2}}{a_1^{2} a_2^{4} a_3^{2}} +\tfrac{5}{8}\,\frac{h^{2}}{a_1^{2} a_2^{2} a_3^{4}} -\tfrac{7}{16}\,\frac{h^{2}}{a_2^{4} a_3^{4}} -\tfrac{1}{8}\,\frac{h^{3}}{a_1^{4} a_2^{4} a_3^{2}}\\
&-\tfrac{1}{8}\,\frac{h^{3}}{a_1^{4} a_2^{2} a_3^{4}} -\tfrac{1}{8}\,\frac{h^{3}}{a_1^{2} a_2^{4} a_3^{4}} -\tfrac{13}{32}\,\frac{h^{4}}{a_1^{4} a_2^{4} a_3^{4}}
\end{aligned}\label{VbixIX}
\end{equation}

It is symmetric under permutations of the $a_{i}$ and reduces to $V_{1}$ of \eqref{Vk} for $a_{i}=a$.

\end{document}